\documentclass[letterpaper,11pt]{article}
\pdfoutput=1

\usepackage[margin=1in]{geometry}
\usepackage{amsmath,amsthm,amsfonts,amssymb,mathtools}
\usepackage{microtype}
\usepackage{booktabs,tabularx,ragged2e,enumitem}
\usepackage{flafter}
\usepackage{tikz}
\usetikzlibrary{arrows.meta,calc,positioning}
\usepackage[hidelinks]{hyperref}
\hypersetup{linktoc=all, bookmarksnumbered=true,
            pdftitle={Continuous Best-Response Dynamics in Concave Games},
            pdfauthor={Abheek Ghosh}}
\usepackage[capitalise,nameinlink,noabbrev]{cleveref}

\definecolor{sea}{HTML}{006258}
\definecolor{navy}{HTML}{203F6B}
\definecolor{rust}{HTML}{963C1F}

\newtheorem{theorem}{Theorem}[section]
\newtheorem{lemma}[theorem]{Lemma}
\newtheorem{proposition}[theorem]{Proposition}
\newtheorem{corollary}[theorem]{Corollary}
\theoremstyle{definition}

\crefname{equation}{equation}{equations}
\AtBeginDocument{%
  }
\newcolumntype{Y}{>{\RaggedRight\arraybackslash}X}
\newcolumntype{L}[1]{>{\RaggedRight\arraybackslash}p{#1}}
\newcommand{\subrow}{\hangindent=1em\hangafter=0\relax}
\DeclareMathOperator*{\argmax}{arg\,max}
\DeclareMathOperator*{\argmin}{arg\,min}
\DeclareMathOperator{\dist}{dist}
\DeclareMathOperator{\diag}{diag}
\DeclareMathOperator{\tr}{tr}
\DeclareMathOperator{\sym}{sym}
\DeclareMathOperator{\BR}{BR}
\newcommand{\R}{\mathbb R}
\newcommand{\E}{\mathbb E}
\newcommand{\one}{\mathbf{1}}
\newcommand{\ii}{\mathrm i}
\newcommand{\amin}{a_{\min}}
\newcommand{\amax}{a_{\max}}
\newcommand{\NE}{\mathcal N}
\newcommand{\dd}{\,\mathrm d}
\newcommand{\ddt}{\frac{\mathrm d}{\mathrm d t}}
\newcommand{\eps}{\varepsilon}

\allowdisplaybreaks
\title{Continuous Best-Response Dynamics in Concave Games}
\author{Abheek Ghosh}
\date{}

\begin{document}

\maketitle

\begin{abstract}
We study the convergence of continuous best-response dynamics in concave games.
Each player continuously adjusts her action toward a best response given the other players' current actions.
We consider both the standard version of these dynamics, in which all players adjust at the same speed, and a generalization with player-specific speeds.

To prove convergence, we use five main techniques.
\begin{enumerate}[label=(\roman*), nosep, leftmargin=2.2em]
\item Bendixson's criterion rules out periodic orbits in the plane.
For two players who choose actions from compact intervals, we use it to prove convergence to a single equilibrium when best responses are unique and continuous, even when there is a continuum of equilibria and the speeds are player-specific.
We also use a higher-dimensional extension of the criterion for games with more players but limited interaction.
\item The Nash gap is a weighted sum of the players' gains from unilateral deviations to their best responses.
In socially concave games, it decreases to zero along every trajectory when the speeds are equal, so the dynamics converge to the set of Nash equilibria.
We also adapt it to monotone games with bilinear interactions and to several applications.
\item A Lyapunov function based on spherical inversion is used for aggregative games.
It measures how far each player would want to change her action if the total action and her share of it changed in the same proportion.
We use it to prove convergence under two conditions on the best responses, even when the speeds are player-specific.
\item Comparison of best responses with future actions is used for congestion games.
At each time, a player's best response is at least as good as any action that she plays later.
We integrate the resulting inequalities over all pairs of times to prove convergence under a condition on the delays, even when the best-response map is not a contraction and the speeds are player-specific.
\item Contraction under budget constraints is used for games in which each player divides a budget among several resources.
By fixing the Lagrange multiplier of each budget constraint, we show that in some of these games the best-response map is a contraction, and we use this to prove convergence even when the speeds are player-specific.
\end{enumerate}
To show that convergence can fail, we construct games that have a unique Nash equilibrium and an attracting periodic orbit.
We mostly obtain such an orbit either through a Hopf bifurcation or by starting from dynamics whose trajectories around the equilibrium are periodic and perturbing them to make one of these orbits attracting.

Using these and other techniques, we study socially concave, monotone, potential, and aggregative games, as well as games with strategic complements.
Our applications include Tullock contests, the Kelly mechanism, Cournot competition, Lottery Blotto, Trading Post, charitable giving, local public goods, networks of bilateral conflicts, and congestion games, including routing on networks.
For many of these games, we give convergence rates of the dynamics, both for the distance to the limit and for the Nash gap.
In several cases, our constructions show that the conditions for convergence are sharp.
\end{abstract}

\clearpage
\pdfbookmark[1]{\contentsname}{contents}
{\small\tableofcontents}
\setcounter{tocdepth}{3}
\clearpage

\section{Introduction}\label{sec:intro}

A Nash equilibrium is an action profile at which no player can improve her utility by unilaterally changing her action.
Nash equilibria are commonly used to predict the behavior of strategic agents.
However, even when a game has a unique Nash equilibrium, it is often unclear how the players would arrive at it.
For example, a firm may know how much it should produce given the current production levels of the other firms, while having limited information about their production costs.
Can the firms reach an equilibrium by repeatedly best responding to one another?

Best-response (BR) dynamics are a particularly simple model of how players might learn to play an equilibrium~\cite[Section~1.4]{fudenberg1998theory}.
They go back to Cournot's analysis of competition between firms~\cite{cournot1838recherches}.
In discrete time, a player who gets an opportunity to update chooses an action that maximizes her utility given the current actions of the other players.
In many applications, however, changing one's action takes time.
For instance, a firm that would like to double its production may have to increase it gradually.
By the time the firm is able to produce the desired quantity, the other firms may have changed their production levels as well.
It is then in the firm's interest to revise its choice of how much to produce.

In this paper, we study \emph{continuous best-response dynamics}.
At each time $t$, all players simultaneously move toward their respective best responses.
More precisely, let $x_i(t)$ be the action of player $i$ and let $b_i(t)$ be an action that maximizes her utility given the current actions of the other players.
In the standard version of these dynamics,
\[
    \dot x_i(t) = b_i(t) - x_i(t).
\]

Continuous BR dynamics arise in several classical settings.
In oligopoly theory, continuous adjustment of outputs toward best responses is commonly used to study the stability of Cournot equilibrium~\cite{corchon1996cournot,okuguchi2008global,snyder2013continuous}.
In the mixed extension of a finite game, where each player's action is a mixed strategy, continuous BR dynamics coincide with the best-response dynamics of evolutionary game theory~\cite{gilboa1991social,matsui1992best,sandholm2010population}.
These dynamics also describe the long-run behavior of fictitious play~\cite{brown1951iterative,robinson1951iterative}, one of the oldest learning rules.
In fictitious play, each player best responds to the empirical distributions of her opponents' past actions.
In round $k$, the empirical distribution of each player's past actions, viewed as a mixed strategy, moves a fraction $1 / k$ of the way toward her best response.
Fictitious play is therefore a discretization of continuous BR dynamics in the mixed extension of the game, with diminishing step sizes~\cite[Example~2.3]{benaim2005stochastic}.
This connection has been used to derive the convergence of fictitious play from that of the continuous dynamics, in potential games~\cite[Section~5.3]{benaim2005stochastic} and in zero-sum games with concave-convex payoffs~\cite{hofbauer2006best}.
The rate of convergence of the continuous dynamics has also been studied, for example in two-player zero-sum games~\cite{harris1998rate} and in potential games~\cite{swenson2018best}.

Players may also differ in how quickly they can change their actions.
For example, a firm with spare capacity may be able to adjust its production faster than a firm that has to install new machinery.
Models of Cournot competition~\cite{okuguchi2008global} and of learning in zero-sum stochastic games~\cite{sayin2022heterogeneity} allow the players to adjust at different speeds.
We therefore also consider a generalization with player-specific speeds.
Each player $i$ has an adjustment speed $a_i > 0$ that is constant over time, and $\dot x_i(t) = a_i (b_i(t) - x_i(t))$.
If the speeds are equal, we recover the standard version by rescaling time.
More generally, if we multiply all speeds by the same positive function of time that is bounded away from zero, every trajectory follows the path of a trajectory with the original speeds, at a different pace (\cref{sec:model:dynamics}).
Thus whether the dynamics converge depends only on the ratios between the players' speeds, which we keep fixed.

If these ratios could change over time, different players could move quickly at different times, so the dynamics could follow many more paths than with constant speeds.
In particular, the players could take turns, with one player moving almost all the way to her best response while the others barely move.
The dynamics would then approximate discrete-time BR dynamics in which the players update one at a time.
Taking turns can prevent convergence even in games in which every trajectory converges for all constant speeds (see the example in \cref{sec:model:dynamics}).

We focus on \emph{concave games}~\cite{rosen1965existence}.
In such games, each player has a convex set of actions and her utility is concave in her own action when the actions of the other players are fixed.
Thus, computing a best response amounts to solving a convex optimization problem.
Moreover, if the action sets are nonempty and compact and the utilities are continuous, as we assume unless stated otherwise, a Nash equilibrium is guaranteed to exist.
Concave games capture a wide variety of economic settings, including competition among firms~\cite{cournot1838recherches}, contests for a prize~\cite{tullock1980efficient}, and allocation of resources among users of a network~\cite{orda1993competitive,kelly1997charging,johari2004efficiency}.
They also include the mixed extension of every finite game.
In the mixed extensions of some finite games with a unique Nash equilibrium, continuous BR dynamics with equal speeds have an attracting periodic orbit~\cite{gaunersdorfer1995fictitious}.
Hence convergence can fail even in concave games with a unique Nash equilibrium.
We ask the following questions.

\begin{quote}
\emph{In which classes of concave games do continuous best-response dynamics converge to a Nash equilibrium?
When does convergence continue to hold if the players adjust at different speeds?}
\end{quote}

\subsection{Our Results}\label{sec:intro:results}

We first present our results for general classes of concave games and then for applications.
\Cref{tab:results} gives an overview of the main results, and the \hyperref[app:guide]{Guide to the Proofs} at the beginning of the appendix says where we prove them.
Most of our convergence results hold for all positive speeds.
In some classes, however, unequal speeds can destroy convergence.
For example, this is the case in socially concave games with three or more players.

When a game has multiple equilibria, we distinguish between convergence to a single equilibrium and convergence to the set of equilibria, which means that the distance to this set tends to zero.
Unless a result states otherwise, our convergence guarantees hold for every initial profile and for all choices among best responses when there are ties.
Many of our results also use the \emph{Nash gap}, a positively weighted sum of the players' gains from unilateral deviations to their best responses.
The Nash gap is zero exactly at Nash equilibria, and if it is small, no player can gain much by deviating, so the profile is an approximate Nash equilibrium.

To show that convergence can fail, we mostly construct games with an attracting periodic orbit, i.e., a periodic orbit that attracts every trajectory starting in some open set of profiles.
In a few cases, we instead exhibit a nonconstant periodic trajectory or show that the trajectories from almost every initial profile fail to converge.
Usually the game depends on the speeds, i.e., for each choice of speeds we construct a different game in which convergence fails.
We say so when a single game prevents convergence for every choice of speeds.

\begin{table}[p]
\centering\footnotesize
\renewcommand{\arraystretch}{1}
\begin{tabularx}{\linewidth}{@{}L{.185\linewidth}YL{.315\linewidth}@{}}
\toprule
Game & Convergence is guaranteed & Convergence can fail\\
\midrule
\multicolumn{3}{@{}l}{\emph{Socially concave and monotone games}}\\\addlinespace[1.5pt]
Socially concave games & equal speeds; two players (\labelcref{thm:social}); $(\kappa - 1) (R - 1)^2 \le R$, if each utility is smooth and strongly concave in the player's own action, with curvature varying by a factor of at most $\kappa$ (\labelcref{thm:social:robust}) & three or more players, for any unequal speeds (\labelcref{thm:social}); if this inequality fails, for speeds $(1, 1, R)$ (\labelcref{thm:social:sharp})\\\addlinespace[1.5pt]
Strongly monotone games & close to the equilibrium, for smooth utilities; globally, for bilinear interactions (\labelcref{thm:rosen}) & three players with scalar actions, even for equal speeds (\labelcref{thm:cycle:strong})\\
\midrule
\multicolumn{3}{@{}l}{\emph{Games with scalar actions}}\\\addlinespace[1.5pt]
Two players & unique and continuous best responses (\labelcref{thm:plane}) & ---\\\addlinespace[1.5pt]
Strategic complements & Lipschitz continuous best responses, and at most three players or a unique equilibrium (\labelcref{thm:order}) & four or more players and several equilibria (\labelcref{thm:order})\\\addlinespace[1.5pt]
Bounded influence & symmetric bounds whose matrix has spectral radius at most one whichever player we delete (\labelcref{thm:influence}) & if this fails and the bounds connect all players, for some speeds (\labelcref{thm:influence})\\\addlinespace[1.5pt]
Aggregative games & best responses with slopes of at least $-1$ that increase at most in proportion to the others' total, if the total stays bounded and away from zero (\labelcref{thm:inv}); slopes from $-1$ to $1 / (n - 2)$ (\labelcref{thm:additive}), or to any bound below $2 / (n - 2)$ for equal speeds (\labelcref{thm:aggregate}) & any upper bound on the slopes above $1 / (n - 2)$, for some speeds (\labelcref{thm:additive}); the bound $2 / (n - 2)$, even for equal speeds (\labelcref{thm:aggregate})\\
\midrule
\multicolumn{3}{@{}l}{\emph{Applications}}\\\addlinespace[1.5pt]
Tullock contests and the Kelly mechanism & power impact functions; two players (\labelcref{thm:contest}); for linear or power values, also some saturating (\labelcref{thm:impact}) and, for equal speeds, all concave impact functions (\labelcref{thm:units}) & $n \ge 3$ with concave impacts and values, even for equal speeds (\labelcref{thm:cycle:contest}); several prizes, for some speeds (\labelcref{thm:lottery})\\\addlinespace[1.5pt]
Cournot competition & prices $A S^{-\nu}$ and more than $\nu$ firms (\labelcref{thm:cournot}); several markets with prices $A - (c_e S_e)^d$ (\labelcref{thm:future:markets}) & at most $\nu$ firms: all outputs tend to zero, not to an equilibrium (\labelcref{thm:cournot})\\\addlinespace[1.5pt]
Lottery Blotto & two players and two battlefields (\labelcref{cor:two}); similar values, for similar speeds or $n = 2$; small budgets (\cref{tab:blotto}) & all other numbers of players and battlefields (\labelcref{thm:cycle:blotto})\\\addlinespace[1.5pt]
Trading Post & fairness parameters in $[1, 2]$; at least $1$, if no buyer gets over $3 / 4$ of a good at some equilibrium; at least $2$, if relative values are similar (\labelcref{thm:ces}); perfect complements, to an equilibrium if one exists (\labelcref{thm:leontief}) & every common fairness parameter outside $[1, 2]$, for equal speeds (\labelcref{thm:ces})\\\addlinespace[1.5pt]
Charitable giving & CES preferences with $\alpha_i > 0$ or fixed proportions; locally, smooth and strongly concave benefits (\labelcref{thm:gifts}) & quadratic benefits (\labelcref{thm:cycle:gifts})\\\addlinespace[1.5pt]
Local public goods & spillovers up to $1 / \sqrt{\lfloor (n - 1)^2 / 4 \rfloor}$; for equal speeds, up to $3 / n$ (\labelcref{thm:public}) & any larger bound, for some speeds, and for equal speeds if $3 \mid n$ (\labelcref{thm:public})\\\addlinespace[1.5pt]
Bilateral conflicts & equal products of stakes in both directions of every cycle, and equal speeds at the ends of every two-edge path (\labelcref{thm:conflict}) & if one of these conditions fails (\labelcref{thm:conflict})\\\addlinespace[1.5pt]
Congestion games, common delays & polynomials of degree $p$ with $(n - 1) (p - 3) \le 4$, for equal speeds (\labelcref{thm:loads}); $p = 2$; $p = 3$ and $R \le 4$ (\labelcref{thm:future:loads}) & $(n - 1) (p - 3) > 4$ (\labelcref{thm:loads}); $p = 3$, for two groups with $R \ge 4000$ (\labelcref{thm:cycle:cubic})\\\addlinespace[1.5pt]
Congestion games, user-specific delays & affine delays with slopes on each resource within a threshold factor of $1 + 4 / \sqrt n + O(1 / n)$ (\labelcref{thm:affine}) & any factor above the threshold, in a single game for all speeds (\labelcref{thm:cycle:affine})\\\addlinespace[1.5pt]
Parallel links, user-specific delays & two users, two links, or links that differ only in capacity (\labelcref{thm:route}); three users, three links, and polynomials of degree at most $4$ (\labelcref{thm:route:many}) & three users and four links; $36$ users, three links, and equal speeds (\labelcref{thm:cycle:route})\\\addlinespace[1.5pt]
Parallel links, common delays & $c_e + d_e S^r$ with equal $c_e$ and $r \ge 1$ (\labelcref{thm:future:power}), or with equal demands and $1 \le r \le 9$ (\labelcref{thm:quartic}) & ---\\
\bottomrule
\end{tabularx}
\caption{\small Main results.
The numbers refer to theorems and corollaries, which state all assumptions.
Unless speeds are mentioned, an entry holds for all positive speeds, and in the last column the game can depend on them.
There are $n$ players, and $R$ is the ratio of the highest to the lowest speed.
Polynomial delays have nonnegative coefficients.
In socially concave games and bilateral conflicts, convergence is to the set of Nash equilibria, except for (\labelcref{thm:social:robust}).}\label{tab:results}
\end{table}

\paragraph{Socially concave games.}
Even-Dar, Mansour, and Nadav~\cite{evendar2009online} introduced socially concave games to study the convergence of regret-minimization dynamics.
In these games, a positively weighted sum of the players' utilities is concave in the action profile, and each player's utility is convex in the actions of the other players.
For example, every two-player zero-sum game with concave-convex payoffs is socially concave.
We analyze these games with the Nash gap, using the weights from the definition of social concavity.
When all speeds equal $a$, we show that at time $t$ the Nash gap is at most $e^{-a t}$ times its initial value, so the dynamics converge to the set of Nash equilibria (\cref{thm:social}).
If the best responses are unique, there is only one equilibrium, and the dynamics converge to it (\cref{sec:gap:social}).
For two-player zero-sum games with concave-convex payoffs, the bound on the Nash gap is due to Hofbauer and Sorin~\cite{hofbauer2006best}, whose result also applies to other games, such as zero-sum polymatrix games (\cref{sec:intro:literature}).
The actions, however, can converge much more slowly than the Nash gap.
Even when the equilibrium is unique, the distance to it can decay arbitrarily slowly (\cref{sec:gap:social}).

With two players, the dynamics converge to the set of Nash equilibria for all positive speeds, even when the actions are multidimensional (\cref{thm:social}).
If in addition each utility is twice continuously differentiable and uniformly strongly concave in the player's own action, the equilibrium is unique, every trajectory converges to it, and the Nash gap is $O(e^{-\amin t})$, where $\amin$ is the smaller speed.
With three or more players, however, unequal speeds can destroy convergence.
For every $n \ge 3$ and all positive speeds that are not all equal, we construct an $n$-player socially concave game with scalar actions, i.e., in which each player's action is a real number (\cref{thm:social}).
Its unique Nash equilibrium is locally attracting, but there is also an attracting periodic orbit.
Thus an arbitrarily small difference in speeds can break the guarantee for equal speeds.

In these examples, the game depends on the speeds.
If we fix a socially concave game with twice continuously differentiable utilities that are uniformly strongly concave in the players' own actions, the dynamics converge to its unique equilibrium whenever the speeds are sufficiently close (\cref{thm:social:robust}).
How close they have to be depends only on how much the curvature of each player's utility in her own action varies across the action profiles.
For example, if this curvature varies by a factor of at most two, the fastest player can adjust up to $2.6$ times as fast as the slowest, for any number of players.
More generally, suppose that it varies by a factor of at most $\kappa$, and let $R$ be the ratio of the highest to the lowest speed.
If $(\kappa - 1) (R - 1)^2 \le R$, the dynamics converge to the unique equilibrium of every such game.
If this inequality fails, some three-player game with the same bound on the curvature has a nonconstant periodic trajectory for the speeds $(1, 1, R)$ (\cref{thm:social:sharp}).

\paragraph{Monotone games.}
Rosen~\cite{rosen1965existence} gave a sufficient condition for the Nash equilibrium of a concave game to be unique.
Consider the \emph{pseudo-gradient}, the vector obtained by concatenating the gradients of the players' utilities, each with respect to the player's own action.
Rosen's condition, called \emph{diagonal strict concavity}, requires the negative of this vector to be a strictly monotone function of the action profile, after a positive rescaling of each player's utility.
Games that satisfy this condition are called strictly monotone.
If the negative pseudo-gradient is instead monotone or strongly monotone after such a rescaling, the game is called monotone or strongly monotone, respectively.
Monotone games are a standard setting for learning and evolutionary dynamics~\cite{hofbauer2009stable,hadikhanloo2022learning} and for network games~\cite{parise2019variational}.
Every socially concave game with twice continuously differentiable utilities is monotone (\cref{sec:model:structure}).
It is natural to ask whether the dynamics always converge to the unique equilibrium of a strictly monotone game.

We show that they need not, even under strong monotonicity and even when the speeds are equal.
For all positive speeds, we construct strongly monotone games with smooth utilities in which the unique Nash equilibrium is locally attracting but there is also an attracting periodic orbit (\cref{thm:cycle:strong}).
There are such games with three players who choose scalar actions, and with two players of whom one has a scalar action and the other an action in $\R^2$.
The socially concave games with unequal speeds described above are also strongly monotone.

Strong monotonicity does, however, guarantee local convergence.
If the utilities are twice continuously differentiable, the equilibrium of a strongly monotone game is locally asymptotically stable for all positive speeds (\cref{thm:rosen}).
Under strict monotonicity, local stability depends on the number of players and the dimensions of their actions, even if each utility is uniformly strongly concave in the player's own action.
The equilibrium is still locally asymptotically stable if there are two players and at least one of them has a scalar action (\cref{thm:null}).
With three players who choose scalar actions, however, the equilibrium can be unstable for any prescribed speeds.
With two players who choose two-dimensional actions, a single game can have attracting periodic orbits arbitrarily close to its equilibrium for every choice of speeds (\cref{thm:cycle:strict}).

If the players interact bilinearly, strict monotonicity does guarantee global convergence.
In such games, each player's utility has the form $x_i^\top (q_i + \sum_{j \ne i} A_{ij} x_j) - c_i(x_i)$, where the cost $c_i$ depends only on the player's own action, and we assume that $c_i$ is twice continuously differentiable.
Every trajectory then converges to the unique equilibrium for all positive speeds, and under strong monotonicity both the distance to the equilibrium and the Nash gap decay exponentially (\cref{thm:rosen}).

Without strict monotonicity, convergence can fail even with bilinear interactions, and we characterize when this happens.
Suppose that the game is monotone and that the costs are strictly convex.
Then for given speeds, some trajectory fails to converge to a single equilibrium if and only if some trajectory oscillates sinusoidally around a Nash equilibrium (\cref{thm:spectrum}).
One can test for such an oscillation using just three action profiles, without knowing an equilibrium.
This characterization gives a simple criterion for networks in which every player has a scalar action, a quadratic cost, and interactions only with her neighbors, through nonpositive coefficients $A_{ij}$.
For all positive speeds, every trajectory of every such monotone game converges to a single equilibrium if and only if the network is bipartite (\cref{cor:graph}).

\paragraph{Potential games.}
In a potential game~\cite{monderer1996potential}, the change in a player's utility from a unilateral deviation equals the change in a single function of the action profile, called the potential.
Examples include Cournot competition with linear demand~\cite{monderer1996potential}.
If the potential is differentiable, it increases along every trajectory until the players reach an equilibrium, so the dynamics converge to the set of Nash equilibria for all positive speeds (\cref{sec:model:potential}).
When the speeds are equal and the potential is continuously differentiable, this is a result of Bena\"im, Hofbauer, and Sorin~\cite[Theorem~5.5]{benaim2005stochastic}.
When there is a continuum of equilibria, however, convergence to this set does not imply that the actions converge.
If the potential is quadratic and strongly concave in each player's action and the action sets are polytopes, we show that every trajectory converges to a single equilibrium and that the distance to it decays exponentially (\cref{prop:potential}).

\paragraph{Two-player games with scalar actions.}
Suppose that each of two players chooses an action from a compact interval and has a continuous, single-valued best response.
We show that for all positive speeds, every trajectory converges to a single Nash equilibrium, even if there is a continuum of equilibria (\cref{thm:plane}).
Corch\'on and Mas-Colell~\cite[Proposition~1]{corchon1996cournot} proved convergence for smooth best responses and nondegenerate equilibria, and a result of McCluskey and Muldowney~\cite{mccluskey1998stability} gives convergence to a single equilibrium for smooth best responses.
Bendixson's criterion rules out periodic orbits of smooth planar vector fields whose divergence is negative.
Without smoothness, the criterion does not apply, and the trajectory from a given initial profile need not be unique.
We instead adapt the proof of the criterion, which uses the flux of the vector field across closed curves (\cref{sec:area:plane}).
Our result does not extend to three players, or to two players if one of them chooses an action in $\R^2$.
In both cases, there can be an attracting periodic orbit even under strong monotonicity (\cref{thm:cycle:strong}).

\paragraph{Strategic complements.}
In games with strategic complements, each player's best response is nondecreasing in the actions of the other players.
Milgrom and Roberts~\cite{milgrom1990rationalizability} showed that in these games, the limit points of a broad class of adaptive dynamics, including discrete-time BR dynamics, lie between the smallest and the largest Nash equilibrium.
For scalar actions and Lipschitz continuous best responses, the same holds for continuous BR dynamics, since these dynamics preserve the coordinatewise order of action profiles.
Hence if the equilibrium is unique, every trajectory converges to it for all positive speeds (\cref{thm:order}).
With several equilibria, however, a trajectory could stay between the smallest and the largest one without converging.
We prove that with at most three players, every trajectory still converges to a single equilibrium for all positive speeds, by adapting an argument of Hirsch~\cite{hirsch1989systems} for three-dimensional systems that preserve the coordinatewise order.
The bound of three players is sharp.
For every $n \ge 4$ and all positive speeds, some $n$-player game with smooth utilities and strictly increasing best responses has a nonconstant periodic trajectory (\cref{thm:order}).

\paragraph{Bounds on the influence of other players.}
In many games, a player's best response increases in some of the other players' actions and decreases in others.
For $n \ge 3$ players with scalar actions, we ask which bounds on the strength of these effects guarantee convergence.
For any two players $i$ and $j$, let $C_{ij} = C_{ji}$ bound how much the best response of each of them changes per unit change in the other's action, and let $C_{ii} = 0$.
If the largest eigenvalue of the matrix $C$ is less than one, the best-response map is a contraction, and convergence is easy to show.
We show that a weaker condition suffices for all positive speeds: for every player, the largest eigenvalue is at most one after we delete her row and column from $C$ (\cref{thm:influence}).
For example, if $C_{ij} = c$ for all $i \ne j$, it suffices that $c \le 1 / (n - 2)$, whereas the best-response map is guaranteed to be a contraction only for $c < 1 / (n - 1)$.
The proof uses a higher-dimensional extension of Bendixson's criterion due to Li and Muldowney~\cite{li1995on}.
The condition is also necessary if the graph with an edge between players $i$ and $j$ whenever $C_{ij} > 0$ is connected.
When the condition fails, some game that satisfies the bounds has a nonconstant periodic trajectory for suitable speeds.

\paragraph{Aggregative games.}
In many economic games, a player's utility depends on the actions of the other players only through an aggregate.
For example, a firm in Cournot competition cares about the total output of its competitors, and a contestant in a Tullock contest cares about the total effort of her opponents.
We study games in which each player has a nonnegative scalar action and her best response is a continuous function $b_i(s)$ of the sum $s$ of the other players' actions.
Our main result for these games gives convergence for all positive speeds under two conditions on the best responses (\cref{thm:inv}).
First, if $s$ increases by $h > 0$, the best response decreases by at most $h$.
Second, if $s$ is multiplied by $c > 1$, the best response is multiplied by at most $c$.
These conditions allow the best response to increase over some ranges of $s$ and to decrease over others, as it does in Tullock contests.
Under the two conditions, every bounded trajectory along which the total action stays bounded away from zero converges to a single profile.
If the utilities are continuous, this profile is a Nash equilibrium.
The proof uses a new Lyapunov function based on spherical inversion (\cref{sec:inv}).

In their analysis of the equilibria of aggregative games, Cornes and Hartley call players who satisfy our two conditions weakly regular~\cite[Definition~7.1]{cornes2005geometry}.
They proved that under strict versions of the conditions, there is at most one Nash equilibrium with positive total action~\cite[Theorem~3.6]{cornes2005geometry}.
Without strictness, there can be a continuum of equilibria, but our result still gives convergence to a single profile.

For $n \ge 3$ players and actions in compact intervals, we also determine which slopes of the best responses guarantee convergence, where a slope is the ratio of the change in $b_i(s)$ to the change in $s$ between two values of $s$.
If all slopes are between $-1$ and $1 / (n - 2)$, the dynamics converge for all positive speeds (\cref{thm:additive}).
When the speeds are equal, slopes between $-1$ and $2 / (n - 2) - \delta$ suffice for any $\delta > 0$ (\cref{thm:aggregate}).
Both bounds are sharp: slopes slightly above $1 / (n - 2)$ allow nonconstant periodic trajectories for some speeds, and slopes of $2 / (n - 2)$ allow them even when the speeds are equal.
Thus allowing different speeds halves the range of positive slopes for which convergence is guaranteed.
The result for all positive speeds uses a modification of our Lyapunov function, and the one for equal speeds uses the higher-dimensional extension of Bendixson's criterion.

\paragraph{Tullock contests and the Kelly mechanism.}
In a Tullock contest~\cite{tullock1980efficient}, players exert costly effort to win a prize.
In the simplest version, each player wins with probability proportional to her effort.
Tullock contests are widely used to model rent seeking and other competitions in which effort raises the chance of winning.
In the Kelly mechanism~\cite{kelly1997charging,johari2004efficiency}, users bid for a divisible resource, such as the capacity of a communication link, and each user receives a share proportional to her bid.
We study both models in a common form (\cref{sec:inv:contest}).
A player's share, which in a contest is her probability of winning, is proportional to her impact, an increasing concave function of her effort.
Her utility is the value of her share minus the cost of her effort.

Elkind, Ghosh, and Goldberg~\cite[Sections~4 and~6, Appendix~B]{elkind2024continuous} considered Tullock contests with winning probabilities proportional to the efforts and with twice differentiable, strictly increasing, and convex costs.
They showed that when the speeds are equal, the dynamics converge to the unique Nash equilibrium if at least two players initially exert positive effort.
They asked whether convergence also holds when the players have different adjustment speeds.
We answer this question in the affirmative under the same assumption on the initial efforts, and we only need the costs to be continuous, strictly increasing, and convex (\cref{thm:contest}).
More generally, convergence holds for all positive speeds when each player's impact is a power $k_i y_i^{r_i}$ of her effort $y_i$ with $0 < r_i \le 1$ and the value of a share is any continuous, strictly increasing, and concave function.
This includes the Kelly mechanism with concave valuations.
For bounded efforts and smooth utilities and costs, the result also extends to contestants whose absolute risk aversion is nonnegative and nonincreasing (\cref{cor:risk}).
We prove these results with the Lyapunov function based on spherical inversion.

For other impact functions, convergence also depends on the curvature of the value functions.
Consider first saturating impact functions, such as $1 - e^{-y}$ and $y / (1 + y)$, which are bounded, as when a firm's investment can bring its production close to a capacity limit but not beyond it.
For a class of impact functions that includes these two examples and the logarithmic function $\log(1 + y)$, we prove convergence for any number of players and all positive speeds if the value functions satisfy a curvature bound (\cref{thm:impact}).
This bound holds for linear value functions, as in Tullock contests, and for concave power functions.

Without this bound, convergence can fail even with these two saturating impact functions, and it can depend on the speed of a single player (\cref{thm:lottery}).
In our example, three players with the same saturating impact function compete for several prizes, which are awarded in independent draws.
Each player can use only a limited number of the prizes that she wins, so the value of a higher winning probability levels off.
Starting from equal speeds, slowing down one player can first create an attracting periodic orbit and then restore global convergence.
The equilibrium is locally attracting for every speed of this player.

With general concave impact functions, the dynamics converge for two players and all positive speeds (\cref{thm:contest}).
With more players and equal speeds, they converge if each value function is linear or a concave power function, and more generally if the curvature of the value functions is not too large (\cref{thm:units}).
Both the distance to the equilibrium and the Nash gap then decay exponentially.
Without such restrictions, convergence can fail, even if the costs are linear and all players have the same strictly concave value function.
For every $n \ge 3$ and $R \ge 1$, there is such a contest with $n$ players that has an attracting periodic orbit whenever the fastest player adjusts at most $R$ times as fast as the slowest, including the case of equal speeds (\cref{thm:cycle:contest}).
At the same time, its unique Nash equilibrium is locally attracting.

We also consider an auction for a divisible good studied by Yang and Hajek~\cite{yang2006revenue}.
As in the Kelly mechanism, each bidder receives a share proportional to her bid, but she pays her bid times the sum of the other bids.
For concave valuations and at least two positive initial bids, the bids converge for all positive speeds to a Nash equilibrium whose allocation maximizes the sum of the valuations (\cref{cor:auction}).

\paragraph{Cournot competition.}
In Cournot competition~\cite{cournot1838recherches}, firms that produce a homogeneous good choose their outputs, and the market price depends on the total output.
We consider convex costs and inverse demand $P(S) = A S^{-\nu}$ with $A, \nu > 0$, for which the price elasticity of demand is the constant $-1 / \nu$.
For this demand and identical positive constant marginal costs, Corch\'on and Torregrosa~\cite{corchon2020cournot} showed that an equilibrium with positive total output exists if and only if the number $n$ of firms exceeds $\nu$.
We show that if $n > \nu$, then for all positive speeds and all strictly increasing, convex, and twice continuously differentiable costs, the outputs converge to the unique Nash equilibrium with positive total output (\cref{thm:cournot}).
When $\nu \ge 1$, we assume, as for contests, that at least two firms initially produce positive quantities.
The proof uses the Lyapunov function based on spherical inversion (\cref{sec:inv:market}).
If $n \le \nu$, there is no Nash equilibrium with positive total output, and all outputs tend to zero.
If $n = \nu$, the market shares converge to $1 / n$, and the Nash gap is $O(t^{-1 - 1 / n})$.
If $n < \nu$, the market shares converge to limits in which a firm that adjusts more slowly has a larger share.
In this case the outputs decay exponentially, but the Nash gap tends to infinity.
The reason is that by producing less, each firm could raise the price enough to increase its revenue, and this gain grows without bound as the total output tends to zero.

We also consider firms that sell in several markets and have convex costs of their total output, possibly with limited capacities.
The price in market $e$ is $A - (c_e S_e)^d$, where $S_e$ is the total quantity sold there.
The intercept $A$ and the exponent $d \ge 1$ are the same in all markets, but the scale factors $c_e > 0$ can differ.
For all positive speeds, the quantities converge to the unique Nash equilibrium, even if the firms can sell in different sets of markets (\cref{thm:future:markets}).

\paragraph{Lottery Blotto and Trading Post with linear valuations.}
In Lottery Blotto~\cite{duffy2015stochastic,li2022lottery}, each player divides a budget among several battlefields, and on each battlefield she wins with probability proportional to her expenditure.
Her utility is the expected sum of her values for the battlefields she wins.
The same game arises in the Trading Post mechanism~\cite{feldman2009proportional}, in which buyers with linear valuations divide their budgets among several goods and receive a fraction of each good proportional to their bids.

With two players and two battlefields, the dynamics converge to a Nash equilibrium for all positive budgets, values, and speeds, provided that both players initially spend positive amounts on both battlefields (\cref{cor:two}).
Indeed, a player's expenditure on the first battlefield determines her expenditure on the second, so she effectively chooses a scalar action, and we can use our result for two-player games with scalar actions.
The speeds can, however, determine which equilibrium the players reach.
In one of our examples, two players who initially split their budgets equally reach one equilibrium when their speeds are equal and another after an arbitrarily small increase in one player's speed (\cref{sec:inv:equal}).
The faster player is then worse off than with equal speeds.

With more players or battlefields, convergence can fail even when the equilibrium is unique.
For all $n, m \ge 2$ with $(n, m) \ne (2, 2)$ and all positive speeds, we construct a game with $n$ players and $m$ battlefields that has a unique Nash equilibrium and an attracting periodic orbit (\cref{thm:cycle:blotto}).
A single game can also prevent convergence for all speeds at once.
If two players have budgets $1 / 2$ and values $(21, 3, 1)$ and $(1, 3, 21)$ for three battlefields, then for all positive speeds the trajectories from almost every initial profile with positive expenditures fail to converge (\cref{thm:cycle:blotto}).

Two kinds of restrictions restore convergence.
Either the players roughly agree on the relative values of the battlefields, or each of them has only a small part of the total budget.
In both cases, we assume that at least two players initially spend a positive amount on each battlefield.

Suppose first that the players agree on the relative values.
Then for any budgets, the dynamics converge if the speeds are equal or there are two players (\cref{cor:common}).
If the budgets are also nearly equal, the dynamics converge for all positive speeds (\cref{thm:balanced}).
The players may also disagree to some extent.
If their relative values are sufficiently close and the speeds are sufficiently close, the dynamics still converge, and the same tolerance works for all numbers of players and battlefields and all budgets (\cref{thm:values}).
With two players, the speeds can then be arbitrary.
For two players with equal budgets, the dynamics converge for all positive speeds even if the players disagree by a factor of up to two about the relative values of any two battlefields (\cref{thm:disagreement}).

If the players disagree more strongly, convergence still holds if every player has a sufficiently small fraction of the total budget.
With two battlefields, the dynamics converge for all positive values and speeds if no player has more than one-third of the total budget (\cref{thm:equal}).
In particular, this covers equal budgets for any number of players $n \ge 3$.
If no player has more than a fraction $\sqrt 2 - 1 \approx 0.41$ of the total budget, the equilibrium is still unique and locally stable, and this bound is sharp.
With $m$ battlefields, our bounds also depend on the largest ratio $\Lambda$ between a player's values for two battlefields.
When the speeds are equal, a fraction of $1 / (64 m \Lambda)$ is sufficient, and for $m \ge 3$ and $\Lambda \ge 80$ this bound is sharp up to a constant factor (\cref{thm:small}).
There is also a bound for all positive speeds that depends only on $m$ and $\Lambda$ (\cref{thm:future:small}).

Finally, we give conditions on the winning probabilities at an equilibrium.
A Nash equilibrium is unique if at this equilibrium, every player wins each battlefield with probability at most about $83.24\%$.
If these probabilities are at most about $82.99\%$, the equilibrium also attracts nearby trajectories for all positive speeds, provided that it is strictly complementary, which is a standard nondegeneracy condition.
Both constants are sharp (\cref{thm:shares}).

\paragraph{Trading Post with CES preferences and with perfect complements.}
A buyer who needs several goods may value an additional unit of a good more when she has little of it.
We model this with preferences that have a constant elasticity of substitution (CES), in which buyer $i$'s marginal value for a share $p$ of good $j$ is $v_{ij} p^{-\alpha_i}$ for some $\alpha_i \ge 0$.
These are the $\alpha$-fair utility functions used to allocate network capacity~\cite{mo2000fair}, and $\alpha_i$ is called the fairness parameter of buyer $i$.
For example, $\alpha_i = 0$ gives linear valuations, and $\alpha_i = 1$ gives proportional fairness.
One application is network slicing, in which mobile network operators divide their budgets among base stations to obtain capacity for their customers~\cite{caballero2019network}.

If every fairness parameter lies in $[1, 2]$, the Nash equilibrium is unique, and for all positive speeds the bids converge to it from every initial profile in which each buyer bids a positive amount on every good (\cref{thm:ces}).
Both the distance to the equilibrium and the Nash gap decay exponentially.
The interval $[1, 2]$ is sharp.
For every common fairness parameter outside it, some market has an attracting periodic orbit when the speeds are equal.
For network slicing, Caballero, Banchs, de Veciana, and Costa-P\'erez~\cite[Assumption~1 and Theorem~2]{caballero2019network} showed that discrete-time BR dynamics converge if every fairness parameter lies in $[1, 2]$ and at least two operators share each base station.
We build on their idea of comparing the ratios between a buyer's new and old bids~\cite[Lemma~3]{caballero2017network}, which we combine with contraction under budget constraints (\cref{sec:budget:ces}).

For larger fairness parameters, convergence is still guaranteed if no buyer receives too large a share of any good, or if the buyers do not disagree too much about the relative values of the goods.
More precisely, we show that the bids converge for all positive speeds in the following two cases (\cref{thm:ces}).
First, every $\alpha_i$ is at least one, and at some equilibrium no buyer receives more than three-quarters of any good.
For example, this holds if every buyer has a counterpart with the same budget, values, and fairness parameter, since the two then receive equal shares at every equilibrium.
Second, every $\alpha_i$ is at least two, and any two buyers' relative values for two goods differ by a factor of at most $2^{1 + \min_i \alpha_i}$.
Thus for given values, the bids converge whenever all fairness parameters are sufficiently large, regardless of the budgets and speeds.

With perfect complements, also called Leontief preferences, a buyer needs some of the goods in fixed proportions, and she bids only on these goods.
For example, a buyer who sends data along a fixed route needs capacity on every link of the route.
Suppose that each good is needed by at least two buyers.
Br{\^a}nzei, Gkatzelis, and Mehta~\cite[Theorem~4.3]{branzei2017nash} showed that a Nash equilibrium then exists if and only if the Fisher market with the same budgets and preferences has equilibrium prices that are positive on all goods.
We show that if every buyer initially bids a positive amount on every good she needs, the bids converge to a single profile for all positive speeds, whether or not a Nash equilibrium exists (\cref{thm:leontief}).
If a Nash equilibrium exists, the limit is a Nash equilibrium, and both the distance to the limit and the Nash gap decay exponentially.
Otherwise the total bid on some good tends to zero.
Since a good with no bids is left unallocated, the limit is then not a Nash equilibrium.
Along the trajectory, however, the buyers still receive their shares of this good, and both the distance to the limit and the Nash gap are $O(1 / t)$.
This order is sharp for the distance to the limit.
In either case, the buyers' utilities converge to their equilibrium utilities in the Fisher market with the same budgets and preferences, and the total expenditures on the goods converge to a vector of equilibrium prices.
We prove this by showing that the dynamics decrease a potential function that Cheung, Cole, and Tao~\cite[Section~6]{cheung2018dynamics} use for proportional response dynamics in Fisher markets.

\paragraph{Charitable giving.}
A donor divides her budget among several projects, such as different public services.
She cares about the total funding of each project, including what the other donors give.
For example, a donor who wants two services provided in fixed proportions has an incentive to give more to whichever service is relatively underfunded.
For such donors, Brandt, Greger, Segal-Halevi, and Suksompong~\cite[Theorem~3]{brandt2025coordinating} prove that the total funding of each project converges when the donors redistribute their budgets one at a time and each of them regularly gets a turn.
We show that under simultaneous continuous adjustment, the individual gifts converge exponentially to a Nash equilibrium for all positive speeds (\cref{thm:gifts}).
The same holds for donors who have CES preferences with positive fairness parameters.
The donors can disagree about the relative importance of the projects and about which projects to fund, and there can be a continuum of equilibria with different individual gifts.

For general continuously differentiable and strictly concave benefits from the funding of each project, all equilibria still give the same total funding to each project.
If the benefits are twice continuously differentiable and their second derivatives are bounded above and below by negative constants, the gifts converge to a single equilibrium from every initial profile sufficiently close to the set of equilibria (\cref{thm:gifts}).
They converge from every initial profile if, for example, there are only two donors or only two projects, or if the graph that connects each donor to the projects that she can fund has no cycles.
In general, however, even quadratic benefits can lead to an attracting periodic orbit, for example with five donors and four projects (\cref{thm:cycle:gifts}).

\paragraph{Local public goods.}
Bramoull\'e and Kranton~\cite{bramoulle2007public} study individuals who benefit from their own contributions to a public good and from those of their neighbors.
For example, a household that acquires information can share it with its neighbors, which reduces their incentive to acquire the same information.
We allow household $i$ to benefit from only a fraction $w_{ij}$ of household $j$'s contribution, which we call the spillover from $j$ to $i$, and the spillovers can be asymmetric.
For $n \ge 3$ households with strictly concave benefit functions and convex costs, we ask how large the spillovers can be without destroying convergence.
We show that for all positive speeds, the dynamics converge if every spillover is at most $1 / \sqrt{\lfloor (n - 1)^2 / 4 \rfloor}$, which is about $2 / n$ for large $n$ (\cref{thm:public}).
With three households, this covers all spillovers.
With four or more, the bound is sharp.
For every larger bound on the spillovers, there is a game with a unique Nash equilibrium and an attracting periodic orbit for suitable speeds.
When the speeds are equal, spillovers up to $3 / n$ suffice.
For $n \ge 6$ divisible by three, larger spillovers allow a nonconstant periodic trajectory even when the speeds are equal.
Thus for every $n \ge 4$, allowing unequal speeds lowers the largest spillover that guarantees convergence, from at least $3 / n$ to $1 / \sqrt{\lfloor (n - 1)^2 / 4 \rfloor}$.
Both convergence results use the higher-dimensional extension of Bendixson's criterion (\cref{sec:area:public}).

\paragraph{Networks of bilateral conflicts.}
In a network of bilateral conflicts~\cite[Section~4.1]{ewerhart2020fictitious}, the players are the vertices of a graph, and each edge is a contest between its two endpoints.
Each player chooses a single action, possibly a vector, which affects all her contests.
For example, the effort a candidate puts into preparing for a series of debates can improve her chances against several opponents.
A player's stake in a contest is her value of winning it, and the two players in a contest may have different stakes.
We assume that each winning probability is concave in the player's own action and convex in her opponent's action, that the costs are convex, and that all these functions are continuously differentiable.

Fix the graph, the stakes, and the speeds.
We show that the dynamics converge to the set of Nash equilibria in every such game if and only if two conditions hold (\cref{thm:conflict}).
First, along every cycle of the graph, the product of the stakes in one direction equals the product in the other direction.
For example, this holds if the graph has no cycles or if the two players in every contest have equal stakes.
Second, the two endpoints of every path of length two have equal speeds.
In a connected graph, the second condition means that all speeds are equal if the graph is not bipartite, and that the speeds are equal on each side if it is bipartite.
If either condition fails, there is such a game with a unique Nash equilibrium and an attracting periodic orbit.

To see why the two conditions guarantee convergence, note that the first one makes the game socially concave.
Indeed, it holds if and only if the players have positive weights such that, on every edge, the two players' stakes multiplied by their weights are equal.
Multiplying each player's utility by her weight then makes every contest constant-sum, apart from the costs.
When the speeds are equal, convergence follows from our result for socially concave games.
On each bipartite component, where the two sides can have different speeds, we treat each side as a single player with a multidimensional action and use the result for two players (\cref{sec:gap:conflict}).

Ewerhart and Valkanova~\cite[Proposition~2]{ewerhart2020fictitious} proved that continuous-time fictitious play converges to the set of Nash equilibria in such networks with finite action sets when the stakes are equal on each edge or the graph has no cycles.
In the case without cycles, they construct such weights.
Our first condition characterizes when such weights exist on a general graph.
The second condition has no counterpart in fictitious play, in which all players adjust at the same speed.

\paragraph{Congestion games.}
In a congestion game, users share resources whose delays increase with the total load, as in traffic and communication networks.
We consider games in which each user chooses her loads on several resources from a nonempty compact convex set of nonnegative load vectors, for example by splitting a shipment among several routes~\cite{orda1993competitive,harks2026monotonicity}.
We first assume that all users experience the same delay on each resource, possibly plus tolls that can differ across users.
A user who moves load to a resource increases the delay on all the load she already sends there, and her best response takes this into account.
Harks~\cite[Theorem~1]{harks2026monotonicity} characterized the delay functions for which every such game without tolls is monotone.
Under this condition, Harks also proved convergence of Frank--Wolfe dynamics~\cite[Corollary~1]{harks2026monotonicity}, in which each user moves toward a minimizer of the linear approximation to her cost.

For continuous BR dynamics, whether convergence is guaranteed depends on the number of users and on how convex the delays are.
When the speeds are equal and the delays are nonconstant polynomials of degree at most $p$ with nonnegative coefficients, the dynamics converge to the unique Nash equilibrium of every such game with $n$ users if and only if $(n - 1) (p - 3) \le 4$ (\cref{thm:loads}).
For example, delays of degree at most three guarantee convergence for any number of users, whereas with delays of degree at most four, convergence is guaranteed if and only if there are at most five users.
If the condition fails, then for all positive speeds there is such a game with a unique Nash equilibrium and an attracting periodic orbit.
We prove convergence with the Nash gap, which we have to modify for two and three users, since it can then increase along a trajectory even though the game is monotone (\cref{sec:gap:traffic}).

When the users adjust at different speeds, the largest degree that guarantees convergence for any number of users drops from three to two (\cref{thm:future:loads}).
For delays of degree at most two, the loads converge exponentially for all positive speeds.
For delays of degree at most three, they converge exponentially if the fastest user adjusts at most four times as fast as the slowest.
We prove both results by comparing the users' best responses with their future actions (\cref{sec:future}).
In general, however, cubic delays do not guarantee convergence.
We construct a routing game on a directed acyclic network in which every user has only two routes and every edge has the same cubic delay (\cref{thm:cycle:cubic}).
Its unique equilibrium is locally attracting for all positive speeds.
The users belong to two groups, and whenever the first group adjusts at least $4000$ times as fast as the second, there is also an attracting periodic orbit.

The delays can also differ across users.
For example, the cost of a minute of delay can depend on the type of shipment.
In this case, even affine delays do not guarantee convergence.
Suppose that all delays are affine with positive slopes and that on each resource, the largest slope is at most $R$ times the smallest.
By \cref{thm:affine}, for any given speeds, the dynamics converge in every such game if and only if
\[
    \lfloor n^2 / 4 \rfloor (R + R^{-1} - 2) \le 4 (n + 1) .
\]
Thus the largest ratio that guarantees convergence is $1 + 4 / \sqrt n + O(1 / n)$.
For every larger ratio, a single game prevents convergence for all positive speeds at once, i.e., the trajectories from almost every initial profile fail to converge (\cref{thm:cycle:affine}).

\paragraph{Routing on parallel links.}
Orda, Rom, and Shimkin~\cite{orda1993competitive} studied congestion games in which users route traffic from a source to a destination over parallel links.
Each user splits a fixed amount of traffic among the links, and the delay functions can differ across users.
Under standard convexity assumptions, the Nash equilibrium is unique~\cite[Theorem~1]{orda1993competitive}, \cite[Proposition~3.1]{richman2015uniqueness}.
We show that with two users or two links, the loads converge to the equilibrium for all positive speeds, and both the distance to it and the Nash gap decay exponentially (\cref{thm:route}).
The same holds for any number of users and links if the links differ only in their capacities.
This means that each link $e$ has a capacity $q_e > 0$ and each user $i$ has a function $\ell_i$ such that her delay on link $e$ is $\ell_i(S / q_e)$, where $S$ is the total traffic on link $e$.
Our proofs use contraction under budget constraints, where the budget is the user's fixed amount of traffic (\cref{sec:budget:route}).
On two links, the game is an aggregative game with strategic substitutes in the users' loads on the first link.
The Lyapunov function of Okuguchi and Yamazaki~\cite{okuguchi2008global,okuguchi2014global} for such games already gives convergence, and we show that it decays exponentially.

Without these restrictions, convergence can fail.
With three users and four links, for all positive speeds there is a game with a unique Nash equilibrium and an attracting periodic orbit (\cref{thm:cycle:route}).
On three links, there are such games with four users and speeds $(1, 1, 1, M)$ for any $M > 32$, and with 36 users and equal speeds.
In the smallest remaining case, three users on three links, the loads converge for all positive speeds if the delays are nonconstant polynomials of degree at most four with nonnegative coefficients (\cref{thm:route:many}).
Whether they converge for all increasing convex delays remains open.
Even with two users, the convergence result does not extend from parallel links to networks that combine links in series and in parallel.
On such a network with seven edges, a single game prevents convergence for all positive speeds at once (\cref{thm:cycle:series}).

If all users experience the same delay on each link, the loads converge for much steeper delays than on general networks.
Suppose that the delay on link $e$ is $c_e + d_e S^r$, where $c_e$ is the travel time without congestion and $d_e > 0$.
The widely used formula of the Bureau of Public Roads has this form with $r = 4$.
If all users send the same amount of traffic, the loads converge for all positive speeds and $1 \le r \le 9$.
For $r = 4$, the amounts can also differ if the fastest user adjusts at most $5 / 2$ times as fast as the slowest (\cref{thm:quartic}).
If the travel times $c_e$ are equal, the loads converge for every $r \ge 1$ and all positive speeds, even if the users send different amounts of traffic and can use different sets of links (\cref{thm:future:power}).

\paragraph{Equal versus player-specific speeds.}
We return to our second question, when convergence continues to hold if the players adjust at different speeds.
Most of our convergence results hold for all positive speeds.
Many of the others use the Nash gap, which often decreases only when the speeds are equal.
Unequal speeds can indeed prevent convergence.
For any unequal speeds of three or more players, convergence fails in some socially concave game.
In other classes, convergence for all positive speeds requires stronger conditions than convergence for equal speeds, namely smaller spillovers for local public goods, smaller slopes of the best responses in aggregative games, and delays of lower degree in congestion games.
The effect of a player's speed need not be monotone.
In our contest with several prizes, slowing down one player can create an attracting periodic orbit, but once she is sufficiently slow, the dynamics converge again (\cref{thm:lottery}).

\paragraph{Rates of convergence.}
For many of these games, we give rates of convergence for both the distance to the limit and the Nash gap.
The two can behave very differently, as the results for socially concave games and for Cournot competition with fewer than $\nu$ firms show.
\Cref{tab:rates,tab:rates:budgets,tab:rates:markets} in \cref{app:rates} compare the two rates across our results.

\subsection{Overview of Techniques}\label{sec:intro:techniques}

We explain the main ideas behind our five techniques in the order of \cref{sec:area,sec:gap,sec:inv,sec:future,sec:budget}.
To our knowledge, the Lyapunov function based on spherical inversion and the comparison with future actions have not been used for best-response dynamics before, whereas the other three extend arguments from the literature.
At the end, we describe how we construct games in which convergence fails.

\paragraph{Bendixson's criterion.}
Suppose that two players have scalar actions $x_1$ and $x_2$ in compact intervals and that each player has a unique best response.
The best response $b_1(x_2)$ of player 1 depends only on $x_2$.
Hence the derivative of $\dot x_1 = a_1 (b_1(x_2) - x_1)$ with respect to $x_1$ is $-a_1$.
Similarly, the derivative of $\dot x_2$ with respect to $x_2$ is $-a_2$.
Thus the divergence of the vector field is the negative constant $-a_1 - a_2$, i.e., the dynamics shrink areas at the rate $a_1 + a_2$.
For smooth best responses, Bendixson's criterion therefore rules out nonconstant periodic orbits.
Indeed, by the divergence theorem the outward flux across such an orbit would be negative, but the flux is zero since the vector field is tangent to the orbit.

The main difficulty is to prove convergence to a \emph{single} equilibrium when there may be a continuum of equilibria and even the trajectory from a given initial profile need not be unique.
In \cref{sec:area}, we use the flux across closed curves to show that every limit point is an equilibrium, assuming only continuity of the best responses.
If there were several limit points, they would form a curve of equilibria.
Along this curve, each player's best response is a strictly monotone function of the other player's action.
Hence the rectangle with two of these equilibria as opposite corners contains the best responses to every profile in it, and a trajectory that enters it can never leave.
If neither of the two equilibria is an endpoint of the curve, however, the trajectory has limit points both inside and outside the rectangle, a contradiction.

For three players with strategic complements, we reduce the problem to the plane (\cref{sec:area:order}).
The dynamics preserve the coordinatewise order of action profiles, and it follows that no two points of a nonconstant periodic trajectory are ordered.
Hence if we project such a trajectory onto a plane along the direction $(1, 1, 1)$, different points have different images, and we can apply the argument about the flux to the projected trajectory.
For other games with more than two players, we use the higher-dimensional extension of Bendixson's criterion due to Li and Muldowney~\cite{li1995on}, which requires the dynamics to shrink the areas of all two-dimensional surfaces.
We apply it to local public goods, to games in which the players have bounded influence on each other, and, when the speeds are equal, to aggregative games whose best responses have bounded slopes.

\paragraph{The Nash gap.}
In socially concave games, the Nash gap, i.e., the weighted sum of the players' gains from deviating to their best responses, decreases if all players adjust at the same speed.
To see why, suppose that every player moves a fraction $\delta$ of the way toward a best response.
If the other players kept their actions fixed, concavity would ensure that player $i$ realizes at least a fraction $\delta$ of the utility gain from best responding.
However, all the other players move as well, changing both the utility of player $i$ and the best response itself.
Social concavity takes care of the first effect.
It makes the weighted sum $\sum_i \lambda_i [u_i(y_i, x_{-i}) - u_i(x)]$ of the players' gains from deviating to a fixed profile $y$ a convex function of the current profile $x$, where the $\lambda_i$ are the weights from the definition of social concavity.
This function is zero at $x = y$, so if all players move a fraction $\delta$ of the way toward $y$, its new value is at most $1 - \delta$ times the old one.
The second effect is more subtle.
A natural attempt is to let $y$ be the profile of the initial best responses.
After the move, however, the gain from deviating to $y$ is only a lower bound on the new Nash gap, whereas we need an upper bound.
In \cref{sec:gap}, we instead let $y$ be the profile of best responses that the players follow at the \emph{end} of a short time interval.
The weighted sum is then exactly the Nash gap at the end of the interval, and at the start it is at most the Nash gap there.
Over a short interval, the players move almost exactly toward $y$, and it follows that the Nash gap decays exponentially.

If the speeds differ, the players no longer move by the same fraction, and this argument fails.
With two players, however, the maximum utility $M_i$ that player $i$ can attain depends only on her opponent's action, so it changes at a rate proportional to the opponent's speed.
In a zero-sum game, for example, $M_i$ measures how much the opponent's action can be exploited.
We first normalize the utilities, without changing the best responses, such that they sum to at most zero at every profile and both maxima are nonnegative.
We then divide each maximum by the opponent's speed and show that the sum $M_1 / a_2 + M_2 / a_1$ decays exponentially and that the players' actual utilities approach their maxima (\cref{sec:gap:social}).

For monotone games, we first rescale the utilities as in the definition of monotonicity.
We then take the Nash gap with the speeds as weights and bound its derivative in terms of the Jacobian of the negative pseudo-gradient (\cref{sec:gap:monotone}).
Monotonicity says that the symmetric part of this Jacobian is positive semidefinite at every profile.
In our bound, however, each player's row of the Jacobian is averaged over the segment from her own action to her best response.
These segments differ across players, so the rows come from different profiles, and the resulting matrix need not have this property.
There are two cases in which this problem does not arise.
Near an equilibrium the segments are short, so for twice continuously differentiable utilities, strong monotonicity gives local convergence.
If the players interact bilinearly, we can average all rows over the same segment, and strict monotonicity gives global convergence for all positive speeds.

Suppose next that a game with bilinear interactions is monotone, but not strictly monotone, and that the costs are strictly convex.
We show that if a trajectory fails to converge to a single equilibrium, its Nash gap has a positive limit.
We then find a set of limit points on which the dynamics preserve distances in a weighted norm, so the points of this set move like those of a rigid body.
It follows that each trajectory in this set is a sum of a constant and finitely many sinusoids.
Similar arguments have been used for nonexpansive systems~\cite[Proposition~19]{holding2017stability}, \cite[Corollary~2]{duvall2024remark}.
By averaging time translates of such a trajectory, we isolate one frequency and obtain a sinusoidal trajectory around an equilibrium (\cref{thm:spectrum}).

We also modify the Nash gap in three applications.
In Lottery Blotto, a best response equalizes a player's marginal utilities on the battlefields on which she spends, so it does not change if we replace the marginal utilities by their logarithms.
When no player holds a large fraction of the total budget, we use the Nash gap of the game with these new marginal utilities (\cref{sec:gap:small}).
In congestion games with two or three users, the Nash gap can increase, and we add to a multiple of it a correction for each resource that depends on the loads and on the users' displacements toward their best responses (\cref{sec:gap:traffic}).
In contests with general impact functions, we measure the gains in units of share instead of utility, i.e., we divide each player's marginal gain at each point along her deviation by her marginal value of the share.
The resulting Nash gap decreases when the speeds are equal and the value functions satisfy a curvature bound (\cref{sec:inv:contest}).

\paragraph{A Lyapunov function based on spherical inversion.}
Consider a Tullock contest with strictly increasing convex costs in which player $i$ exerts effort $x_i$ and wins with probability proportional to $x_i$.
If the players adjust at different speeds, it is difficult to find a quantity that moves in a predictable direction.
For example, a player's share $p_i = x_i / S$ of the total effort $S$ can fall even while she raises her effort, because the other players raise theirs faster.
We therefore keep track of both the total effort and the shares, which Cornes and Hartley~\cite{cornes2005geometry} also use to analyze the equilibria of aggregative games.

Let $b_i(s)$ be player $i$'s optimal effort when the other players exert a total effort $s > 0$, and let
\[
    w_i = \frac{b_i(S - x_i) - x_i}{S}
\]
be the difference between her optimal and current effort, divided by the total effort.
We can think of $w_i$ as her incentive to increase her effort.
The two conditions on the best responses in \cref{sec:intro:results} imply that $w_i$ does not increase if $S$ grows and $p_i$ stays the same, or if $p_i$ grows and $S$ stays the same.
Indeed, multiplying $S$ by $c > 1$ for a fixed $p_i$ multiplies both $x_i$ and the opponents' effort by $c$, and the best response by at most $c$.
Raising $p_i$ by $\delta$ for a fixed $S$ raises $x_i$ by $S \delta$ and reduces the opponents' effort by the same amount, so the best response rises by at most $S \delta$.

Our Lyapunov function measures how far each player would want to change her effort if the total effort and her share changed in the same proportion.
Consider a player with positive effort.
If $w_i > 0$, we imagine that $S$ and $p_i$ grow in the same proportion until $w_i$ reaches zero, and we integrate $w_i$ with respect to $\log S$ along the way (\cref{fig:inv}).
If $w_i < 0$, we imagine that both shrink instead, and we integrate $-w_i$.
We weight each player's integral by her speed $a_i$ and add the results.
Along a trajectory, $S$ and $p_i$ can move in opposite directions, and the weighted integral of player $i$ can then increase.
We show in \cref{sec:inv}, however, that its rate of change is at most $-(\dot S / S) \dot p_i$.
Since the shares always sum to one, these bounds add up to zero, so the function is nonincreasing for all positive speeds.
This gives \cref{thm:inv}, which we apply to contests in which the winning probabilities are proportional to the efforts, to the Kelly mechanism, and to Cournot competition with more than $\nu$ firms.
For Lottery Blotto with two battlefields and for aggregative games with bounded slopes, we integrate along a different path.

The name of the function has a geometric reason.
If $S$ and $p_i$ change in the same proportion, the ratio $p_i / S$ stays fixed.
This ratio is the square of the $i$th coordinate of the vector that inversion in the unit sphere assigns to $(\sqrt{x_1}, \ldots, \sqrt{x_n})$.

With nonlinear impact functions, the players adjust their efforts and not their impacts, so we have to adapt this construction.
Let $x_i$ and $b_i$ now be player $i$'s current and optimal impact, and let $S$ be the total impact.
If she adjusted her impact directly, $w_i$ would equal $\dot x_i / (a_i S)$.
For power impact functions, the construction still works if we use this ratio in place of $w_i$.
For other impact functions, such as saturating ones, the ratio can increase with the player's share, and the argument no longer works.
For a player with such an impact function, we instead hold her impact fixed.
Assuming that her current effort is optimal for some total impact of the other players, we vary their total impact until it reaches this value, and we integrate the difference between her optimal and current efforts along the way.
The resulting term satisfies the same bound as before, so we can add it to the terms of the other players (\cref{sec:inv:contest}).

\paragraph{Comparing best responses with future actions.}
Consider a user who routes traffic over a network.
Her best response depends on the traffic of the other users, which changes over time.
However, every split of her own traffic that she will use later is already feasible now.
Hence against the other users' current traffic, her best response costs her no more than any split that she will use later.
We can use this comparison for every user and every pair of times, although the users themselves need no information about the future.

To combine these comparisons for users with different speeds, we replace the future split by a slightly different one.
Let $v_i = (x_i(t + h) - x_i(t)) / h$ be the average velocity of user $i$ over the next $h$ units of time.
Her current best response is $x_i(t) + \dot x_i(t) / a_i$, and we compare it with $x_i(t) + v_i / a_i$, the split toward which she would be moving if her current velocity were $v_i$.
This split is also feasible, since it lies between $x_i(t)$ and a weighted average of her best responses during these $h$ units of time (\cref{fig:future}).
Let $m_i$ be the vector of her marginal costs at her best response.
Since no feasible split costs less, and since the two splits differ by $(\dot x_i(t) - v_i) / a_i$, we obtain
\[
    m_i^\top (\dot x_i(t) - v_i) \le 0 .
\]
This inequality compares her current velocity with her average velocity in the future, and we can add it over all users, although they adjust at different speeds.

To see what this gives, consider a periodic trajectory in a network in which the delay on each edge equals its total load.
The marginal costs are then linear in the loads and the velocities, and if we average the sum of these inequalities over a period, we find that a sum of squares is at most zero.
It contains the square of $x_{ie}(t) - x_{ie}(t + h)$ for the load $x_{ie}$ of every user $i$ on every edge $e$, so the loads must be constant, whatever the speeds.
With quadratic delays that are the same for all users, the idea still works if we also integrate over all $h > 0$ with suitable weights.
In \cref{sec:future}, we extend this argument to prove convergence from every initial profile.
We also use the comparison with future actions for routing on parallel links, for Cournot competition in several markets, and for Lottery Blotto with small budgets.
Unlike the next technique, it does not require the best-response map to be a contraction.
For example, this map is not a contraction when three or more users with equal demands split their traffic between two links with the same affine delay.

\paragraph{Contraction under budget constraints.}
In some games in which each player divides a budget among several resources, we can show that the best-response map is a contraction.
For example, consider how a buyer in Trading Post responds when the other buyers change their bids.
We determine the change in her optimal bids in two steps.
We first keep the Lagrange multiplier of her budget constraint fixed, so that we can analyze the optimal bid on each good separately.
The resulting bids need not add up to her budget, so we then adjust the multiplier until they do.
This either raises all bids or lowers all of them, and in total only by the amount that is missing or left over after the first step.
Hence a bound on the changes in the first step also controls the second.
With CES preferences and fairness parameters in $[1, 2]$, we show in \cref{sec:budget} that if the other buyers' total bids change by factors between $1 / c$ and $c$, where $c > 1$, then a buyer's optimal bids change by factors strictly between $1 / c$ and $c$, and this improvement is uniform on compact sets of positive bids.
For routing on parallel links with two users, we show that the distance of a user's best response from her equilibrium loads is at most a fixed fraction, less than one, of the distance of the other user's current loads from their equilibrium values.
In both cases, the player who is currently farthest from the equilibrium moves toward a point that is closer to it, whatever her speed.
Hence the distance to the equilibrium decays exponentially for all positive speeds (\cref{thm:ces,thm:route}).

For Lottery Blotto and charitable giving, we measure the changes differently.
In Lottery Blotto, an optimal expenditure can be zero, so we cannot measure changes by factors, and we instead compare the expenditures per unit of value on pairs of battlefields.
In charitable giving, the individual gifts need not move toward one equilibrium, so we study the total funding of each project instead (\cref{sec:further}).

\paragraph{Non-convergence.}
We construct most of our games with an attracting periodic orbit in one of two ways (\cref{sec:failure}).
The first is a Hopf bifurcation.
We vary a parameter of the game until the equilibrium loses its stability, i.e., until a pair of eigenvalues of the Jacobian at the equilibrium crosses the imaginary axis.
Almost all trajectories that start close to the equilibrium then spiral away from it, and we show that they settle on a small periodic orbit around it.
In strongly monotone games with smooth utilities, however, the equilibrium is always locally attracting, so there is no such bifurcation.
For these games, we use the second way.
We start from dynamics with a whole family of periodic trajectories and perturb the utilities such that one of these trajectories becomes attracting.

In some cases, we use other constructions.
For contests and charitable giving, we directly analyze the return map, which sends each point at which a trajectory crosses a given surface to its next crossing.
For routing with cubic delays, we first prescribe a periodic trajectory.
The dynamics then determine what each user's best response must be at every time, and we choose the resources such that these responses are optimal.

\subsection{Related Work}\label{sec:intro:literature}

We discussed the closest prior results together with our results in \cref{sec:intro:results}.
Here we discuss further related work.

\paragraph{Continuous best-response dynamics.}
Hofbauer and Sorin~\cite[Section~2, equations (4)--(6)]{hofbauer2006best} proved that when the speeds are equal, the dynamics converge to the set of Nash equilibria in two-player zero-sum games with continuous concave-convex payoffs.
If both speeds are one, the sum of the two players' gains from best responding at time $t$ is at most $e^{-t}$ times its initial value.
As in our results, their analysis allows players to have multiple best responses.
In contrast, Barron, Goebel, and Jensen~\cite{barron2010best} gave examples of periodic behavior in continuous games.
Our counterexamples show that attracting periodic orbits are possible even under restrictions such as strong monotonicity that guarantee a unique equilibrium.

\paragraph{The Nash gap and social concavity.}
The Nikaid\^o--Isoda function $\Psi(x, y)$~\cite{nikaido1955note} is a weighted sum of the utility gains from the unilateral deviations from $x_i$ to $y_i$, each evaluated with all other actions held fixed at their values in $x$.
Maximizing over $y$ gives the Nash gap at $x$.
The same maximization problem arises in relaxation algorithms for computing Nash equilibria~\cite{uryasev1994relaxation,krawczyk2000relaxation}.
For example, one can update the current profile $x$ by moving a fraction $h$ of the way toward a maximizer of $\Psi(x, \cdot)$.
Dividing the resulting change in $x$ by $h$ gives the velocity of the continuous BR dynamics when all speeds are one.

The formulation of equilibrium computation as a saddle point problem using $\Psi$ goes back at least to Fl{\aa}m and Ruszczy{\'n}ski~\cite[Proposition~5]{flam1994convex}.
Suppose $\Psi$ is convex in $x$, concave in $y$, and antisymmetric, i.e., $\Psi(x, y) = -\Psi(y, x)$.
With unit weights, this holds, for example, in zero-sum polymatrix games, in which the players interact bilinearly in pairs and their utilities always sum to zero.
One can then apply the result of Hofbauer and Sorin~\cite{hofbauer2006best} to the two-player zero-sum game in which one player minimizes $\Psi$ over $x$ and the other maximizes it over $y$.
At $(x, x)$, antisymmetry implies that a maximizer of $\Psi(x, \cdot)$ also minimizes $\Psi(\cdot, x)$.
Hence when all speeds are one, each trajectory of the original game gives a trajectory of the zero-sum game in which the two players always choose the same profile.
Along this trajectory the gap in the zero-sum game is twice the original Nash gap.
Social concavity gives the required convexity and concavity, but $\Psi$ need not be antisymmetric.
Our proof for equal speeds does not need antisymmetry.

In their analysis of learning in stochastic games, Sayin and Cetiner~\cite[equations (10)--(14)]{sayin2022heterogeneity} consider auxiliary matrix games in which two players adjust at different speeds.
Their Lyapunov function weights the difference between each player's best-response payoff and her minimax value by her adjustment speed.
Our proof for two players with different speeds uses the same weighting, since dividing each player's term by her opponent's speed is equivalent to multiplying it by her own speed, up to a common factor.

\paragraph{Monotone games.}
Consider games in which each player chooses a point in a simplex and her utility is linear in her action minus a convex cost of that action.
Her best response is then a perturbed best response with the cost as the regularizer.
Suppose the coefficients of the linear terms define a continuously differentiable stable population game.
Then the convergence results of Hofbauer and Sandholm~\cite[Theorem~5.2]{hofbauer2009stable} and Hadikhanloo, Laraki, Mertikopoulos, and Sorin~\cite[Theorem~4.2(b)]{hadikhanloo2022learning} apply to the dynamics with equal speeds, for strictly convex costs satisfying their respective regularity assumptions.
For a general concave utility, one could replace the utility by its linear approximation in the player's own action, but a maximizer of this approximation need not be a best response.
This distinction matters in congestion games, where a best-responding user takes into account how rerouting her traffic changes the delays.

Parise and Ozdaglar~\cite[Lemma~2 and Theorem~1]{parise2019variational} consider network games in which each player's cost is a positive definite quadratic form in her action plus a linear term.
The coefficients of the linear term can depend nonlinearly on a weighted sum of her neighbors' actions.
Under strong monotonicity they prove convergence of the dynamics with equal speeds, using the sum of the players' utility gains from best responding.
For bilinear interactions, we allow any twice continuously differentiable convex cost of a player's own action and prove convergence under strict monotonicity, for all positive speeds.

\paragraph{Aggregative games, Lottery Blotto, and Trading Post.}
Cornes and Hartley~\cite[Theorem~10.1]{cornes2005geometry} proved that the equilibrium is locally asymptotically stable for all positive speeds in aggregative games with smooth payoffs that satisfy differential versions of their conditions for uniqueness.
They assume that the equilibrium is noncritical, i.e., that every player with zero equilibrium action has best response zero at all nearby profiles.
When $m \ge 2$ players have positive equilibrium actions, they also require the slope of each best response at the equilibrium to be less than $1 / (m - 1)$.
\Cref{thm:inv} needs neither smoothness nor these two assumptions, and it gives convergence of every bounded trajectory along which the total action stays bounded away from zero.
Okuguchi and Yamazaki~\cite[Theorem~2]{okuguchi2008global}, \cite[Theorem~3]{okuguchi2014global} proved global stability for a class of aggregative games with strategic substitutes, allowing different adjustment speeds.
In contrast, the conditions of \cref{thm:inv} allow a player's best response to be increasing over some ranges of the aggregate and decreasing over others.
Moreover, the Lyapunov function of Okuguchi and Yamazaki depends on the deviations of the actions from their equilibrium values, whereas ours does not refer to an equilibrium, so it also applies when there is a continuum of equilibria.

For the Kelly mechanism with strictly increasing, concave, and continuously differentiable valuations and an equilibrium at which every user bids a positive amount, Nadav, Johari, and Roughgarden~\cite[Theorems~5 and~10]{nadav2011uncoupled} proved that different dynamics converge to the Nash equilibrium from every profile of positive bids.
In these dynamics, each user changes her bid at a rate equal to her bid times the derivative of her utility with respect to her bid.
Their analysis treats the users' shares and the total bid separately, with a potential defined on the shares.

For Lottery Blotto, Duffy and Matros~\cite[Theorem~1]{duffy2015stochastic} characterize the unique equilibrium when players agree on the relative values of the battlefields.
In this case, the dynamics converge to this equilibrium if the speeds are equal or there are two players (\cref{cor:common}), and for all positive speeds if the budgets are nearly equal (\cref{thm:balanced}).
Li and Zheng~\cite[Proposition~1]{li2022lottery} establish existence and characterize pure Nash equilibria in a generalization of two-player Lottery Blotto with asymmetric budgets and valuations.
For Trading Post with linear valuations, Feldman, Lai, and Zhang~\cite[Claim~4]{feldman2009proportional} give an example with four buyers and two goods.
One buyer bids only on the first good and another only on the second, while the other two cycle by alternating best responses.
We show that an attracting periodic orbit is possible with two buyers and three goods when both buyers adjust simultaneously and continuously.

\paragraph{Comparisons across time.}
Integrated inequalities comparing the values of a function at different times have also been used to study stability in control theory.
For example, Heath and Wills~\cite{heath2007zames} use such inequalities for the solution of a quadratic program in a feedback system.
Our comparison uses the fact that the players are moving toward exact optimizers, and that each future action is feasible in the current optimization problem.
To integrate the inequalities over time, we use an integral representation from the study of fractional powers of operators~\cite{biswas2024sharp}.
We derive the identity we need in \cref{app:future:identity}, including the terms at the endpoints of a finite time interval.

\paragraph{Organization.}
\Cref{sec:model} defines the dynamics and several classes of games.
\Cref{sec:area,sec:gap,sec:inv,sec:future,sec:budget} develop the five techniques, each together with the classes and models that are its main applications.
\Cref{sec:further} studies three applications for which we need several of the techniques.
\Cref{sec:failure} constructs games in which convergence fails.
Most proofs are in the appendix, which follows the order of the main text.
Some proofs use finite calculations, such as checking the signs of polynomial coefficients, which we verify by computer in exact arithmetic.
\Cref{app:checks} lists these calculations and the programs.

\section{Preliminaries}\label{sec:model}

This section defines the dynamics and the classes of games that several later sections use.
We define the other classes and the economic models in the sections in which we study them.

\subsection{Concave Games}\label{sec:model:games}

There are $n \ge 2$ players, indexed by $[n] = \{1, \ldots, n\}$.
Player $i$ chooses an action $x_i$ from a set $X_i \subseteq \R^{d_i}$.
We denote the action profile by $x = (x_1, \ldots, x_n)$ and the actions of all players except $i$ by $x_{-i}$.
We write $X = \prod_{i \in [n]} X_i$ and $X_{-i} = \prod_{j \ne i} X_j$.
Given an action profile $x$, player $i$ receives utility $u_i(x)$.

We study \emph{concave games}~\cite{rosen1965existence}.
Unless stated otherwise, we make the following assumptions for each player $i$.
\begin{enumerate}[label=(\roman*)]
    \item The action set $X_i$ is nonempty, compact, and convex.
    \item The utility function $u_i \colon X \to \R$ is continuous.
    \item For every $x_{-i} \in X_{-i}$, the function $u_i(\cdot, x_{-i})$ is concave on $X_i$.
\end{enumerate}
Some of the economic models that we study have unbounded action sets, or utilities that are discontinuous where no player spends on some resource.
For these models we state the assumptions and the allowed initial profiles separately.

A \emph{best response} of player $i$ to $x_{-i}$ is an action that maximizes her utility given $x_{-i}$.
The set of all such actions is
\[
    \BR_i(x_{-i}) = \argmax_{y_i \in X_i} u_i(y_i, x_{-i}).
\]
This set is nonempty and compact because $X_i$ is compact and $u_i$ is continuous, and it is convex because $u_i(\cdot, x_{-i})$ is concave.
When the best response is unique, we denote it by $b_i(x_{-i})$.

An action profile $x^*$ is a \emph{Nash equilibrium} if no player can increase her utility by changing only her own action, i.e., for every player $i$ and every $y_i \in X_i$,
\[
    u_i(x_i^*, x_{-i}^*) \ge u_i(y_i, x_{-i}^*).
\]
Equivalently, $x_i^* \in \BR_i(x_{-i}^*)$ for every $i$.
We denote the set of Nash equilibria by $\NE$.
Under the above assumptions, $\NE$ is nonempty.
Indeed, the correspondence $x \mapsto \prod_i \BR_i(x_{-i})$ has nonempty convex values and, since the utilities are continuous, a closed graph.
Hence it has a fixed point by Kakutani's theorem.

\subsection{Continuous Best-Response Dynamics}\label{sec:model:dynamics}

Let $x(0) \in X$ be the initial action profile.
At time $t$, each player $i$ chooses a best response $b_i(t)$ to $x_{-i}(t)$ and moves toward it with a velocity proportional to the difference $b_i(t) - x_i(t)$.
The constant of proportionality is player $i$'s adjustment speed $a_i > 0$, which does not change over time.
The dynamics are given by
\begin{equation}\label{eq:br}
    \dot x_i(t) = a_i \big(b_i(t) - x_i(t)\big),
    \qquad b_i(t) \in \BR_i(x_{-i}(t)), \qquad i \in [n].
\end{equation}
In the standard version of the dynamics, $a_i = 1$ for every $i$.
We write $\amin = \min_i a_i$ and $\amax = \max_i a_i$ for the slowest and the fastest speed.

A \emph{trajectory} is a locally absolutely continuous function $x \colon [0, \infty) \to X$ that satisfies equation~\eqref{eq:br} for almost every $t$.
We write $b(t)$ for the profile of the best responses $b_i(t)$ that the players follow at time $t$.
When a player has several best responses, we allow any choice among them.
Even when all best responses are unique, a trajectory need not be uniquely determined by $x(0)$, as we illustrate in \cref{sec:area:plane}.

To see what the speeds mean, suppose first that the other players do not move and that player $i$ has a unique best response $b_i$ to their actions.
Then her action at time $t$ is
\[
    x_i(t) = e^{-a_i t} x_i(0) + (1 - e^{-a_i t}) b_i.
\]
Thus, after one unit of time she has covered a fraction $1 - e^{-a_i}$ of the distance to her best response.
In general, the other players move as well, so her best response changes over time.
Integrating equation~\eqref{eq:br} gives
\begin{equation}\label{eq:average}
    x_i(t) = e^{-a_i (t - s)} x_i(s) + \int_s^t a_i e^{-a_i (t - v)} b_i(v) \dd v,
    \qquad t \ge s.
\end{equation}
In other words, her action is a weighted average of an earlier action and the best responses since then, with more weight on recent best responses.
In particular, when actions are nonnegative, any coordinate that is initially positive remains positive at every finite time.
This observation is useful in games in which a best response may not exist at the boundary.

Multiplying all speeds by the same factor only rescales time.
Hence only the ratios between the speeds matter for convergence, and if the speeds are equal, we can assume that they are all one.
The common factor can also vary over time.
Suppose that each speed $a_i$ is replaced by $g(t) a_i$, where $g$ is locally integrable and $g(t) \ge c$ for some constant $c > 0$.
Write $\tau(t) = \int_0^t g(s) \dd s$, which increases from zero to infinity.
If $x$ is a trajectory for the speeds $g(t) a_i$, then the function $y$ defined by $y(\tau(t)) = x(t)$ is a trajectory for the speeds $a_i$.
Thus $x(t)$ converges if and only if $y$ does, and a bound $O(e^{-\gamma \tau})$ on the distance of $y(\tau)$ to its limit gives the bound $O(e^{-\gamma c t})$ for $x(t)$.

The situation is different if the ratios between the speeds change over time.
The players can then take turns, and convergence can fail even when it holds for all constant speeds.
For example, consider two players with actions in $[-1, 1]$ and utilities $u_1(x) = -(x_1 - 2 x_2)^2$ and $u_2(x) = -(x_2 + 2 x_1)^2$.
The unique Nash equilibrium is $(0, 0)$, and every trajectory converges to it for all constant speeds (\cref{thm:plane}).
Suppose instead that in every unit of time one of the players has a large speed $M$ and the other has the speed $1 / M$, and that they then exchange these speeds.
In each turn, the slow player barely moves while the fast player moves almost all the way to her best response, whose absolute value is $\min\{2 |x_j|, 1\}$ if her opponent plays $x_j$.
In \cref{app:switching} we show that for large $M$, the trajectory from $(0, \eps)$ therefore moves away from the equilibrium, however small $\eps > 0$ is, and then visits neighborhoods of the four corners of $[-1, 1]^2$ in cyclic order.
For this reason, we keep the speeds constant over time.

\paragraph{Existence of trajectories.}
Under the assumptions in \cref{sec:model:games}, there exists a trajectory from every initial profile.
We obtain it as a limit of discrete updates
\[
    x_i \gets (1 - h a_i) x_i + h a_i b_i, \qquad b_i \in \BR_i(x_{-i}),
\]
in which all players update simultaneously and each update takes $h$ units of time.
For $0 < h \le 1 / \amax$, each new action is a convex combination of two feasible actions, so it is feasible.
As $h$ tends to zero, a subsequence of the resulting piecewise linear paths converges uniformly on compact time intervals.
In \cref{app:existence} we use the upper semicontinuity of the best responses and the convexity of $\BR_i(x_{-i})$ to show that the limit is a trajectory.

\paragraph{Limit sets.}
The \emph{limit set} of a trajectory is the set of its limit points as $t \to \infty$.
Since $X$ is compact, the limit set is nonempty, compact, and connected, and the distance of $x(t)$ from it tends to zero.
A \emph{complete trajectory} is a locally absolutely continuous function $x \colon \R \to X$ that satisfies equation~\eqref{eq:br} for almost every $t \in \R$, so it also extends infinitely far into the past.
Through every point of a limit set passes a complete trajectory that stays in the limit set (\cref{app:existence}).

We often use limit sets as follows.
Suppose that a continuous function is nonincreasing along a trajectory.
Then its values converge, so it takes the same value at all points of the limit set.
In particular, it is constant along every complete trajectory in the limit set.
In many games this is possible only if the players are at an equilibrium.

\paragraph{Convergence and the Nash gap.}
We say that a trajectory converges to a Nash equilibrium if there is an $x^* \in \NE$ such that $x(t) \to x^*$ as $t \to \infty$.
A weaker guarantee is convergence to the \emph{set} of Nash equilibria, i.e.,
\[
    \dist(x(t), \NE) = \inf_{x^* \in \NE} \|x(t) - x^*\| \longrightarrow 0.
\]
The two guarantees coincide when the equilibrium is unique.
Unless stated otherwise, a convergence result holds for every trajectory from the specified initial profiles.
By an \emph{attracting periodic orbit} we mean a nonconstant periodic orbit that attracts the trajectories from all profiles in some nonempty open subset of $X$.

The largest gain of player $i$ from a unilateral deviation at $x$ is
\[
    g_i(x) = \max_{y_i \in X_i} u_i(y_i, x_{-i}) - u_i(x).
\]
For positive weights $\lambda_1, \ldots, \lambda_n$, we define the \emph{Nash gap} by
\[
    G_\lambda(x) = \sum_{i = 1}^n \lambda_i g_i(x).
\]
Each $g_i$ is nonnegative, and $G_\lambda(x) = 0$ if and only if $x \in \NE$.
Under the assumptions in \cref{sec:model:games}, the Nash gap is continuous on the compact set $X$ by Berge's maximum theorem.
It follows that $G_\lambda(x(t)) \to 0$ if and only if the trajectory converges to the set of Nash equilibria.

The dynamics depend on the utilities only through the best responses.
Therefore, two games with the same best responses have the same trajectories.
In several proofs we use this to replace the utilities by others that are easier to analyze.
The gains from deviations can differ between the two games, so a bound on the Nash gap of one of them does not directly give a bound for the other.

\paragraph{Rates of convergence.}
When a trajectory has a limit $x^\infty$, we measure how fast it converges by the Euclidean distance $\|x(t) - x^\infty\|_2$.
This is the distance between the actions that the players adjust in equation~\eqref{eq:br}.
For example, in a contest we measure the distance in efforts, even when the probability of winning depends nonlinearly on effort.
If the trajectory approaches the set of Nash equilibria without converging to a point, we can still measure its distance to that set.

To measure incentives, we use the Nash gap for the original utilities of the game, even when a proof uses other utilities with the same best responses.
The rate at which it tends to zero does not depend on the weights, and it is also the rate for the largest gain of any player.
To state this precisely, fix a unit $\sigma_i > 0$ for each player's utility.
For a bounded, nonconstant utility we can take $\sigma_i = \sup_X u_i - \inf_X u_i$, which amounts to normalizing the utility to $[0, 1]$.
For an unbounded utility we can use another unit, such as the value of the prize in a Tullock contest.
Whenever the gains are finite, let $R(x) = \max_i \{g_i(x) / \sigma_i\}$.
The profile $x$ is an $\eps$-Nash equilibrium in these units if $R(x) \le \eps$.
For any fixed positive weights,
\begin{equation}\label{eq:rates:units}
    \big(\min_i \lambda_i \sigma_i\big) R(x) \le G_\lambda(x)
    \le \Big(\sum_i \lambda_i \sigma_i\Big) R(x).
\end{equation}
We specify the weights only when they affect the constants in a bound.

We say that a quantity $D(t) \ge 0$ decays \emph{exponentially} if it is $O(e^{-\gamma t})$ for some $\gamma > 0$, and we call $\gamma$ a \emph{decay exponent}.
This means that $D(t) \le C e^{-\gamma t}$ for all $t \ge t_0$, where $C$ and $t_0$ may depend on the game, the speeds, and the trajectory.
A bound in terms of the initial value, such as $D(t) \le D(0) e^{-\gamma t}$ for all $t \ge 0$, is stronger.
When we give an exponent for a class of games, the exponent is the same for the whole class, but $C$ and $t_0$ need not be unless we say so.

\subsection{Classes of Concave Games}\label{sec:model:structure}

\paragraph{Socially concave games.}
A game is \emph{socially concave}~\cite{evendar2009online} if there exist weights $\lambda_i > 0$ such that
\begin{enumerate}[label=(\roman*)]
    \item $\sum_i \lambda_i u_i(x)$ is concave in the entire action profile $x$, and
    \item for every $i$ and every fixed action $y_i \in X_i$, the function $u_i(y_i, x_{-i})$ is convex in $x_{-i}$.
\end{enumerate}
For instance, consider a two-player zero-sum game in which each player's utility is concave in her own action.
The utilities sum to zero, so (i) holds with unit weights.
Each player's utility is the negative of her opponent's utility, which is concave in the opponent's action, so (ii) holds as well.

\paragraph{Monotone games.}
Suppose the utilities are differentiable.
For fixed weights $\lambda_i > 0$, let $F$ denote the negative weighted pseudo-gradient, i.e.,
\[
    F(x) = (F_1(x), \ldots, F_n(x)), \qquad F_i(x) = -\lambda_i \nabla_i u_i(x),
\]
where $\nabla_i$ denotes the gradient with respect to $x_i$.
We call the game \emph{monotone} if, for some choice of positive weights,
\[
    \langle F(x) - F(y), x - y \rangle \ge 0 \qquad \text{for all } x, y \in X.
\]
If the inequality is strict whenever $x \ne y$, the game is \emph{strictly monotone}.
This is Rosen's condition of \emph{diagonal strict concavity}~\cite{rosen1965existence}.
The game is \emph{strongly monotone} if the left-hand side is at least $\mu \|x - y\|^2$ for some $\mu > 0$ and all $x, y \in X$.

A strictly monotone game has exactly one Nash equilibrium.
Indeed, suppose that $x$ and $y$ are both Nash equilibria.
The first-order optimality conditions of the players at $x$ give $\langle F(x), y - x \rangle \ge 0$, and those at $y$ give $\langle F(y), x - y \rangle \ge 0$.
Adding the two inequalities contradicts strict monotonicity unless $x = y$.

Every socially concave game with twice continuously differentiable utilities is monotone with the same weights.
To see this, fix $y, z \in X$ and let $h = z - y$.
For each $i$, let $h^{(-i)}$ be the vector obtained from $h$ by replacing $h_i$ with zero.
Since $X$ is a product, we can move from any point $x$ in the relative interior of the segment from $y$ to $z$ a small distance in the directions $\pm h$ and $\pm h^{(-i)}$ without leaving $X$.
Social concavity therefore gives
\[
    \sum_i \lambda_i h^\top \nabla^2 u_i(x) h \le 0,
    \qquad
    \big(h^{(-i)}\big)^\top \nabla^2 u_i(x) h^{(-i)} \ge 0.
\]
We subtract the weighted sum of the second inequalities from the first and collect the terms that involve $h_i$.
This gives
\[
    2 h^\top DF(x) h \ge \sum_i \lambda_i h_i^\top \big(-\nabla^2_{ii} u_i(x)\big) h_i.
\]
The right-hand side is nonnegative because each utility is concave in the player's own action.
Integrating along the segment from $y$ to $z$ proves monotonicity.
If the utilities are uniformly strongly concave in the players' own actions, the same argument gives strong monotonicity, so the Nash equilibrium is unique.

Thus, among games with twice continuously differentiable utilities, the socially concave games are a subclass of the monotone games.
The distinction matters for the dynamics.
When the speeds are equal, every trajectory of a socially concave game converges to the set of Nash equilibria (\cref{thm:social}), whereas even a strongly monotone game can have an attracting periodic orbit (\cref{thm:cycle:strong}).

\paragraph{Aggregative games.}
In an \emph{aggregative game}, each player chooses a scalar action, and her utility depends on the actions of the other players only through their sum.
We write $S = \sum_j x_j$ for the total action and $s_i = S - x_i$ for the sum of the other players' actions.
For example, in Cournot competition, $x_i$ is the output of firm $i$, and the price depends on the total output $S$.
When player $i$ has a unique best response to $s_i$, we denote it by $b_i(s_i)$.
Most of our results for these games only require that the best response depend on the other players' actions through $s_i$.

\subsection{Potential Games}\label{sec:model:potential}

The dynamics are easiest to analyze when a single function increases whenever a player improves her utility.
In a weighted potential game~\cite{monderer1996potential}, there is a function, called the potential, such that any unilateral deviation changes the player's utility by a positive constant, which depends only on the player, times the change in the potential.
In a concave game such a potential is concave in each player's action.

It is convenient to work with the negative of the potential, so that all players minimize the same function.
More generally, suppose there is a differentiable function $H \colon X \to \R$ such that $H(\cdot, x_{-i})$ is convex and
\[
    \BR_i(x_{-i}) = \argmin_{y_i \in X_i} H(y_i, x_{-i})
\]
for every $i$ and $x_{-i}$.
The function $H$ need not be jointly convex.
Consider a profile $x$ and any best responses $b_i$, and let $\Delta_i(x) = H(x) - H(b_i, x_{-i})$ be the amount by which player $i$ alone can decrease $H$.
By convexity in $x_i$,
\[
    \langle \nabla_i H(x), b_i - x_i \rangle \le -\Delta_i(x).
\]
Thus each player's movement contributes a nonpositive term to the derivative of $H$, even though all players move simultaneously.

More precisely, let $D^+$ denote the upper right derivative with respect to time.
Then
\begin{equation}\label{eq:potential:decrease}
    D^+ H(x(t)) \le -\sum_i a_i \Delta_i(x(t)).
\end{equation}
This holds at every time, even when the best responses change discontinuously.
To see why, let $\bar b_i(h)$ be the average of player $i$'s best responses on $[t, t + h]$, with weights proportional to $e^{a_i v}$ at time $v$.
By equation~\eqref{eq:average},
\[
    \frac{x_i(t + h) - x_i(t)}{h} =
    \frac{1 - e^{-a_i h}}{h} \big(\bar b_i(h) - x_i(t)\big).
\]
As $h$ tends to zero, the first factor tends to $a_i$.
Every limit point of $\bar b_i(h)$ belongs to $\BR_i(x_{-i}(t))$, since $\BR_i$ is upper semicontinuous with convex values.
Applying the preceding inequality to these limit points gives \eqref{eq:potential:decrease}.

By the comparison principle for upper right derivatives, we can integrate \eqref{eq:potential:decrease} over time, which gives
\[
    \int_0^\infty \sum_i a_i \Delta_i(x(t)) \dd t \le H(x(0)) - \min_{x \in X} H(x).
\]
Each $\Delta_i$ is continuous on $X$, and the trajectory has bounded velocity.
Hence the integrand is uniformly continuous in $t$, so it tends to zero.
Since the sum of the $\Delta_i$ vanishes exactly at the Nash equilibria, the trajectory converges to the set of Nash equilibria.
When the speeds are equal and the players have a common payoff function that is continuously differentiable and concave in each player's action, this result is due to Bena\"im, Hofbauer, and Sorin~\cite[Theorem~5.5]{benaim2005stochastic}.

For some potential games we obtain convergence to a single equilibrium even when there is a continuum of equilibria.
For example, suppose that a player's utility is the sum of a quadratic function $h_i(x_i)$ and the interaction terms $x_i^\top A_{ij} x_j$ over $j \ne i$.
If $A_{ij} = A_{ji}^\top$, we can take
\[
    H(x) = -\sum_i h_i(x_i) - \sum_{i < j} x_i^\top A_{ij} x_j.
\]
The following result covers such games if each $h_i$ is strongly concave and the action sets are polytopes, for example because the players have budget or capacity constraints.

\begin{proposition}\label[proposition]{prop:potential}
Suppose that each action set $X_i$ is a polytope, that $H$ is a quadratic function that is strongly convex in each player's action, and that $\BR_i(x_{-i}) = \argmin_{y_i \in X_i} H(y_i, x_{-i})$ for every player $i$.
Then for all positive speeds, every trajectory converges to a Nash equilibrium, and the distance to its limit decays exponentially.
\end{proposition}
The difficulty is that a small change in the other players' actions can change which constraints bind at a best response.
We therefore evaluate the gradient of $H$ at the profile $b$ of best responses instead of at $x$.
By optimality, $-\nabla_i H(b_i, x_{-i})$ lies in the normal cone of $X_i$ at $b_i$.
Since $H$ is quadratic, replacing $x_{-i}$ by $b_{-i}$ changes this gradient by at most a constant times $\|b - x\|$.
Thus the distance from $-\nabla H(b)$ to the normal cone of $X$ at $b$ is $O(\|b - x\|)$.
In \cref{app:prop:potential:proof}, we use this bound to show that the remaining distance the players travel decays exponentially.

\section{Bendixson's Criterion and Area Contraction}\label{sec:area}

A periodic orbit in the plane encloses a region, and the dynamics map this region onto itself.
If the dynamics shrink areas, there can be no such orbit.
This is Bendixson's criterion, and it is particularly easy to apply to best-response dynamics.
A player's best response does not depend on her own action, so we can compute how fast areas shrink without computing any best response.

We first use this observation for two players with scalar actions.
For more players, we study two ways of recovering the argument.
With strategic complements, we can reduce the dynamics of three players to a plane.
In other games, we show that the dynamics shrink the areas of all two-dimensional surfaces.
We use this for aggregative games, for games in which we can bound how strongly the players influence one another, and for local public goods.

\subsection{Two Players with Scalar Actions}\label{sec:area:plane}

Let $x$ and $y$ denote the actions of the two players, and let $b_1(y)$ and $b_2(x)$ be their best responses.
The dynamics are given by the vector field
\[
    f(x, y) = \big(a_1 (b_1(y) - x), a_2 (b_2(x) - y)\big).
\]
Since $b_1$ does not depend on $x$ and $b_2$ does not depend on $y$, the divergence of $f$ is $-a_1 - a_2$ wherever the best responses are differentiable.
By the divergence theorem, the net outward flux of $f$ across a rectifiable simple closed curve is then $-(a_1 + a_2)$ times the area enclosed by the curve.

This identity holds even if the best responses are only continuous.
The best responses enter the flux through the integrals of $a_1 b_1(y) \dd y$ and $-a_2 b_2(x) \dd x$ around the curve.
Both integrals vanish, because each integrand depends only on the variable of integration (\cref{app:thm:plane:proof}).

Now consider a nonconstant periodic trajectory.
Even if trajectories are not unique, it traces a set that contains a rectifiable simple closed curve (\cref{app:thm:plane:proof}).
The flux across this curve is zero because $f$ is tangent to it almost everywhere.
This contradicts the identity, so there is no nonconstant periodic trajectory.
The following theorem says more, since a trajectory might fail to converge to a single point even if there is no periodic orbit.

\begin{theorem}\label{thm:plane}
Suppose that each of two players chooses an action from a compact interval and has a continuous, single-valued best response.
Then for every pair of positive speeds, every trajectory converges to a Nash equilibrium.
\end{theorem}

Corch\'on and Mas-Colell~\cite[Proposition~1]{corchon1996cournot} prove convergence for smooth best responses and nondegenerate equilibria.
McCluskey and Muldowney~\cite{mccluskey1998stability} show that for smooth planar vector fields that satisfy Bendixson's criterion, the limit set of a trajectory is either empty or a single equilibrium, even when the equilibria are not isolated.
In \cref{thm:plane} the best responses need not be differentiable, and even the trajectory from a given initial profile need not be unique.
For example, let $b_1(y) = \sqrt y$ and $b_2(x) = \sqrt x$ on $[0, 1]$, and let both speeds be one.
Then a trajectory can stay at the equilibrium $(0, 0)$ until an arbitrary time $\tau$ and then follow $x(t) = y(t) = (1 - e^{-(t - \tau) / 2})^2$.

The proof in \cref{app:thm:plane:proof} has three steps, and the first two use the identity for the flux.
First, a trajectory cannot return to a point that it has visited unless it stayed at this point in the meantime.
Second, every limit point of a trajectory is an equilibrium.
Suppose instead that the velocity at some limit point is nonzero.
Then the trajectory crosses a short segment through this point infinitely often.
The segment and the pieces of the trajectory between successive crossings form closed curves that contradict the identity for the flux.

Third, the trajectory has only one limit point.
The limit set is connected, so if it contained two distinct points, it would contain a curve of equilibria.
We take two equilibria on this curve as opposite corners of a rectangle, chosen so that some limit points lie outside the rectangle.
Along the curve, $b_1(b_2(x)) = x$, so $b_2$ is monotone there.
Hence $b_2$ maps the rectangle's interval of first coordinates onto its interval of second coordinates, and $b_1$ maps it back.
The rectangle therefore contains the best responses to every profile in it, so a trajectory cannot leave its interior.
Some equilibrium on the curve lies in this interior.
Since this equilibrium is a limit point, the trajectory enters the interior and stays there, which contradicts the choice of the rectangle.

\Cref{thm:plane} applies to every strictly monotone game in which two players choose scalar actions from compact intervals.
Indeed, strict monotonicity implies that each utility is strictly concave in the player's own action, so the best responses are unique and continuous.

If a game covered by \cref{thm:plane} has several equilibria, the speeds can determine which of them the players reach.
We give an example for Lottery Blotto in \cref{sec:inv:equal}.

Without unique best responses, the theorem fails, even when the utilities are concave.
On $[-1, 1]^2$, let the utility of the first player be zero, and let that of the second player be $-(y - x)^2$.
Every action of the first player is then a best response.
With unit speeds, she can choose the best response $(\sin t + \cos t) / 2$ at time $t$.
Then $x(t) = (\sin t) / 2$ and $y(t) = (\sin t - \cos t) / 4$ form a trajectory, and it does not approach the set of Nash equilibria, which is the diagonal $x = y$.

\subsection{Strategic Complements}\label{sec:area:order}

For scalar actions and single-valued best responses, we use the term \emph{strategic complements} when each player's best response is nondecreasing in each of her opponents' actions.
We use the term \emph{strategic substitutes} when the best responses are nonincreasing.
Increasing and decreasing differences of the utilities imply these respective properties.

Consider a game with strategic complements in which the actions come from compact intervals and the best responses are Lipschitz continuous.
Then trajectories are unique, and the dynamics preserve the coordinatewise order of profiles.
In other words, if two trajectories start at profiles $x(0) \le y(0)$, then $x(t) \le y(t)$ for all $t \ge 0$.
Consider the trajectory that starts at the smallest profile.
Since $x(s) \ge x(0)$ for every $s \ge 0$, order preservation gives $x(t + s) \ge x(t)$ for all $t$, so this trajectory increases over time and converges to a Nash equilibrium.
By order preservation, it also stays below every Nash equilibrium, so its limit is the smallest one.
Similarly, the trajectory from the largest profile decreases and converges to the largest Nash equilibrium.
Every other trajectory lies between these two, so its limit points lie between the smallest and the largest Nash equilibrium.
Thus if the Nash equilibrium is unique, every trajectory converges to it.
With several equilibria, however, the two bounding trajectories converge to different equilibria, and they do not determine the limit of the trajectories between them.

\begin{theorem}\label{thm:order}
Suppose that each player chooses an action from a compact interval and has a single-valued best response that is Lipschitz continuous and nondecreasing in each of the other players' actions.
If $n \le 3$ or the Nash equilibrium is unique, then for all positive speeds every trajectory converges to a Nash equilibrium.
For every $n \ge 4$ and all positive speeds, there is a game with smooth utilities and strictly increasing best responses that has a nonconstant periodic trajectory.
\end{theorem}

For two players this follows from \cref{thm:plane}.
For three players we adapt Hirsch's projection argument for cooperative systems~\cite[Section~1 and Theorem~7]{hirsch1989systems}, i.e., systems in which the rate of change of each coordinate is nondecreasing in the other coordinates.
We consider two cases.

Suppose first that a trajectory visits two ordered profiles, say $x(t_0) \le x(t_0 + s)$ for some $s > 0$.
By order preservation, the sequence $x(t_0 + k s)$ for $k = 0, 1, 2, \ldots$ is then nondecreasing.
Since it is bounded, it converges.
The trajectory that starts at its limit returns to the limit after time $s$, so it is periodic.
If we can rule out nonconstant periodic trajectories, the limit is an equilibrium, and the whole trajectory converges to it.

Suppose next that no two distinct profiles on the trajectory are ordered.
We then project the trajectory along the direction $(1, 1, 1)$ onto the orthogonal plane.
Write the difference of two profiles on the trajectory as $p + h (1, 1, 1)$, where $p$ lies in this plane.
If $|h| > \|p\|_\infty$, the two profiles would be ordered.
Hence the projection is injective on the trajectory, and the height of the trajectory above the plane is a Lipschitz continuous function of the projected point.
In \cref{app:thm:order:proof} we extend this height function to the entire plane so that the inequality $|h| \le \|p\|_\infty$ still holds for all pairs of points.
The projected trajectory then follows a vector field in the plane.
Since the best responses are nondecreasing, the outward flux of this field across every rectifiable simple closed curve is at most $-\sum_i a_i + \max_i a_i$ times the enclosed area, and this factor is negative.
As for two players, it follows that the projected velocity is zero at every limit point.
If a limit point were not an equilibrium, the trajectory would move in the direction $(1, 1, 1)$ or $(-1, -1, -1)$ near it, which is impossible since no two of its profiles are ordered.
Finally, any two distinct equilibria are ordered, and we use this to show that there is only one limit point.

The second case also covers all nonconstant periodic trajectories, so it rules them out and thereby completes the first case.
Indeed, if a periodic trajectory satisfies $x(t_0) \le x(t_0 + s)$, then $x(t) \le x(t + s)$ for all $t \ge t_0$.
Integrating over a period gives equality in every coordinate, so the two profiles coincide.
\Cref{app:thm:order:proof} gives the details and constructs the examples for every $n \ge 4$.

\subsection{Area Contraction in Higher Dimensions}\label{sec:area:higher}

If $n$ players have scalar actions, the divergence of the vector field is still constant and equal to $-\sum_i a_i$.
In dimension three or more, however, a flow can shrink volumes and still have a periodic orbit.
We need to know what happens to two-dimensional areas.

Suppose that the flow shrinks all two-dimensional areas at an exponential rate, and consider a surface spanned by a periodic orbit.
The flow maps this surface to other surfaces spanned by the same orbit, and their areas tend to zero.
This is impossible.
The vector field is tangent to the orbit, so its integral along the orbit is positive.
By Stokes' theorem, however, this integral is at most a constant times the area of any surface spanned by the orbit.
Li and Muldowney~\cite{li1995on} turn this idea into a convergence theorem.
Flows that shrink two-dimensional areas at an exponential rate are also called $2$-contracting~\cite{wu2022k}.

We can choose how to measure areas.
Let $P$ be a constant positive definite matrix, and measure lengths and areas in the inner product $\langle u, v \rangle_P = u^\top P v$.
Let $f$ be the vector field, and assume for now that it is smooth.
Take two vectors that are orthonormal in this inner product, and let $U$ be the matrix with these two columns, so that $U^\top P U = I_2$.
If the columns evolve according to the linearized dynamics $\dot U = Df(x) U$, the area of the parallelogram that they span changes at the rate
\begin{equation}\label{eq:area}
    \tr\big(U^\top P Df(x) U\big).
\end{equation}
This follows by differentiating the square root of the determinant of the Gram matrix $U^\top P U$.
We look for a matrix $P$ for which this rate is at most a negative constant for all such $U$ and all profiles $x$.
The following version also covers best responses that are not smooth, for example because an action reaches the boundary of its interval.

\begin{proposition}\label[proposition]{prop:area}
Suppose that $f$ is a locally uniform limit on $\R^d$ of smooth, globally Lipschitz vector fields with a common Lipschitz constant.
Suppose also that in a fixed inner product and for some $\gamma > 0$, the rate \eqref{eq:area} is at most $-\gamma$ for each of these fields, at every point and on every two-dimensional plane.
Then every bounded trajectory of $\dot x = f(x)$ converges to a single stationary point.
\end{proposition}

We prove the proposition in \cref{app:area:curve}.
Convergence to a single point requires some care.
If a trajectory approaches a continuum of equilibria, ruling out periodic orbits would still allow it to move back and forth along this set at ever smaller velocities.
We therefore compare a piece of the trajectory with a much later piece that lies closer to the limit set, and join the two pieces by two short segments.
Around the resulting closed curve we integrate a vector field that measures the displacement along the first piece and vanishes on the second.
The bound on the rate \eqref{eq:area} then gives a bound on this displacement in terms of the lengths of the two short segments.

\subsection{Aggregative Games}\label{sec:area:aggregate}

We now apply area contraction to aggregative games.
In the following theorem, the best responses may be increasing over some ranges of $s_i$ and decreasing over others, as long as their slopes are not too large.

\begin{theorem}\label{thm:aggregate}
Let $n \ge 3$.
Suppose that each player chooses an action from a compact interval and has a unique best response $b_i(s_i)$, which depends only on the sum $s_i = \sum_{j \ne i} x_j$ of the other players' actions and is Lipschitz continuous.
Suppose also that for some $\delta > 0$ and almost every $s_i$,
\[
    -1 \le b_i'(s_i) \le \frac{2}{n - 2} - \delta .
\]
Then, when the speeds are equal, every trajectory converges to a Nash equilibrium.
If the upper bound is relaxed to $b_i'(s_i) \le 2 / (n - 2)$, there is such a game with $b_i'(s_i) \ge -1/2$ that has a nonconstant periodic trajectory when the speeds are equal.
\end{theorem}

For example, suppose that the players contribute to one project.
Player $i$ values the total contribution $S$ at $V_i(S)$ and pays $C_i(x_i)$ for her own contribution $x_i$, where $V_i$ and $C_i$ are twice continuously differentiable and $C_i'' > 0$.
Let $k = V_i''(S) / C_i''(x_i)$, which compares the curvature of the benefit with that of the cost.
If $k < 1$, the utility is strictly concave in $x_i$.
Differentiating the first-order condition $V_i'(x_i + s_i) = C_i'(x_i)$ shows that an interior best response has slope $k / (1 - k)$.
This slope is always greater than $-1$, and it is less than $2 / (n - 2)$ if and only if $k < 2 / n$.
Thus \cref{thm:aggregate} applies if $k < 2 / n$ at every feasible profile.
This allows each $V_i$ to be convex over some ranges of $S$ and concave over others.
(By compactness, the slopes then satisfy the upper bound for some $\delta > 0$.
Moreover, $C_i'' - V_i'' = C_i'' (1 - k)$ is bounded away from zero, so the best response is Lipschitz continuous, and its derivative vanishes almost everywhere on the set where it equals an endpoint of the action interval.)
\Cref{thm:additive} below gives convergence for all positive speeds if $k \le 1 / (n - 1)$ everywhere.

The proof of \cref{thm:aggregate} in \cref{app:thm:aggregate:proof} uses the matrix $P = I + \one \one^\top$.
The largest value of the rate \eqref{eq:area} over all $U$ is the sum of the two largest eigenvalues of $P^{-1/2} \sym(P Df) P^{-1/2}$, where $\sym(M) = (M + M^\top) / 2$.
This matrix is affine in the slopes $b_i'$, and the sum of the two largest eigenvalues of a symmetric matrix is a convex function of the matrix.
Hence the rate is a convex function of the slopes, and it suffices to show that it is nonpositive at the vertices of the box $[-1, 2 / (n - 2)]^n$.
Our choice of $P$ simplifies this calculation, because $\sym(P Df)$ is then the sum of a diagonal matrix and a multiple of $\one \one^\top$.

To obtain a strictly negative rate, we use the slope vector zero, at which the rate is $-2$ when the common speed is one.
If the slopes are bounded away from $-1$, every allowed slope vector is a convex combination of zero and a point of the box, with a weight on zero that is bounded away from zero.
Then all areas shrink at an exponential rate, and \cref{prop:area} applies.

If some slopes can equal $-1$, areas can stay constant on certain planes, and we need another argument.
We bound the circulation $\oint f \cdot \dd x$ around a small parallelogram by a constant times the rate at which it loses area.
Along a trajectory, the integral of $f \cdot \dd x$ equals the integral of $\|\dot x\|^2$ over time.
Closing a piece of the trajectory by a short segment therefore bounds the integral of $\|\dot x\|^2$ between two visits near the same point.
We then use the restrictions on the slopes to show that the trajectory cannot drift along a continuum of equilibria.

\subsection{Bounds on the Influence of Other Players}\label{sec:area:graph}

Suppose that, for each pair of players, we know how much one player's action can affect the other's best response.
We allow the effect to be positive for some action profiles and negative for others.
Let $C$ be a symmetric nonnegative matrix with zero diagonal, and suppose that the best responses satisfy
\begin{equation}\label{eq:area:graph}
    |b_i(x_{-i}) - b_i(y_{-i})| \le \sum_{j \ne i} C_{ij} |x_j - y_j| .
\end{equation}
Only the bounds are symmetric, not the best responses.
For example, one player may respond to another who ignores her entirely.
If the bounds are not symmetric, we can sometimes make them symmetric by changing the units of the players' actions.

Write $C_{-j}$ for the matrix obtained by deleting row and column $j$, and write $\rho$ for the spectral radius.
We assume that the graph with an edge $ij$ whenever $C_{ij} > 0$ is connected, since otherwise we can study its components separately.

\begin{theorem}\label{thm:influence}
Let $n \ge 3$ and suppose that each player chooses an action from a compact interval and has a unique best response satisfying \eqref{eq:area:graph}.
If
\[
    \max_j \rho(C_{-j}) \le 1 ,
\]
then every trajectory converges to a Nash equilibrium for all positive speeds.
If the inequality fails, there is a game satisfying the same bounds with smooth utilities strictly concave in the player's own action, a unique Nash equilibrium, and a nonconstant periodic trajectory for a choice of two distinct speeds.
\end{theorem}

For example, if every pair of players has the same bound $c$, the condition is $c \le 1 / (n - 2)$.

To understand the condition, suppose first that $\rho(C) < 1$.
Then the best-response map is a contraction in a weighted maximum norm, and convergence is easy to show.
The theorem requires a bound only after we delete a player.
If $\rho(C_{-j}) < 1$, the best responses of the other players form a contraction when player $j$'s action is fixed, for example in the maximum norm with the weights $(I - C_{-j})^{-1} \one$.
The full map need not be a contraction, and the game can have several equilibria.

The reason for deleting a player becomes visible when we compute how areas change.
Let $u$ and $v$ be two solutions of the linearized dynamics, and let $Y_{ij} = u_i v_j - v_i u_j$ be the signed area of the projection onto coordinates $i$ and $j$ of the parallelogram that they span.
We give coordinate $i$ the weight $1 / a_i$ in the inner product.
The squared area of the parallelogram is then $\sum_{i < j} Y_{ij}^2 / (a_i a_j)$, and its derivative is a sum of quadratic forms, one for each column of the matrix $Y$.
Since $Y_{jj} = 0$, the form for column $j$ involves only the players other than $j$, so we need only $C_{-j}$ to bound it.
If $\max_j \rho(C_{-j}) = 1$, areas still decrease strictly unless the graph is a cycle, and we handle this case separately in \cref{app:influence}.

\subsection{Local Public Goods}\label{sec:area:public}

A household can benefit from a public good provided by its neighbors as well as from its own contribution~\cite{bramoulle2007public}.
For example, a household that acquires information can share it with its neighbors, which reduces their incentive to acquire the same information.
Let $x_i \in [0, M_i]$ be household $i$'s contribution, and let $w_{ij} \in [0, 1]$ be the fraction of household $j$'s contribution that benefits household $i$, which we call the \emph{spillover} from $j$ to $i$.
The spillovers can be asymmetric, i.e., $w_{ij}$ and $w_{ji}$ need not be equal.
Household $i$ receives $s_i = \sum_{j \ne i} w_{ij} x_j$ from the others, and its utility is
\[
    u_i(x) = V_i(x_i + s_i) - C_i(x_i).
\]
We assume that the benefit function $V_i$ is continuous, increasing, and strictly concave, and that the cost function $C_i$ is continuous and convex.
Hence the best response is unique.

If the spillovers are symmetric and the costs are linear, the best responses minimize a common quadratic function, and convergence follows from \cref{prop:potential}.
We ask how large asymmetric spillovers can be such that the dynamics still converge in every network.

\begin{theorem}\label{thm:public}
Let $n \ge 3$ and $0 < c \le 1$, and suppose that $w_{ij} \le c$ for all $i \ne j$.
If
\[
    c \le \frac{1}{\sqrt{\lfloor (n - 1)^2 / 4 \rfloor}},
\]
then for all positive speeds every trajectory converges to a Nash equilibrium.
For every larger $c \le 1$, there is a game with a unique Nash equilibrium and an attracting periodic orbit when the players adjust at suitable speeds taking two distinct values.
When the speeds are equal, $c \le 3 / n$ suffices for convergence.
If $n$ is divisible by three, then for every $3 / n < c \le 1$ there is a game with a nonconstant periodic trajectory when the speeds are equal.
\end{theorem}

In particular, with three households the dynamics converge for all spillovers and all speeds, whereas with four households there can be an attracting periodic orbit.
As $n$ grows, the bound for arbitrary speeds is asymptotically $2 / n$, whereas the bound for equal speeds is $3 / n$.

The proof needs only one property of the best responses: they are nonincreasing and $1$-Lipschitz in $s_i$.
In other words, when a household receives more from the others, it does not contribute more, and the total amount from which it benefits does not fall.
To show this, note first that $V_i$ is concave, so the utility has decreasing differences in $x_i$ and $s_i$.
Hence the best response cannot increase when $s_i$ increases.
Now suppose that when $s_i$ increases by $h > 0$, the best response decreases by more than $h$, from $x$ to $y < x - h$.
We compare these choices with the contribution $y + h$ against $s_i$ and the contribution $x - h$ against $s_i + h$.
The household's total benefits are the same two values as before, only interchanged.
The two new contributions have the same sum as $x$ and $y$ but are closer together, so by convexity the sum of their costs is not larger.
This contradicts the uniqueness of the two best responses.

We now explain where the bound for arbitrary speeds comes from.
Assume that the best responses are differentiable, and write $d_i = -b_i'(s_i) \in [0, 1]$.
Let $W$ be the matrix with entries $w_{ik}$ for $i \ne k$ and zero diagonal, and let $D = \diag(d_1, \ldots, d_n)$.
We measure areas as in \cref{sec:area:graph}.
If $Y_j$ denotes the $j$th column of the matrix $Y$ defined there, the linearized dynamics give
\[
    -\frac12 \ddt \sum_{i < j} \frac{Y_{ij}^2}{a_i a_j}
    = \sum_j \frac{1}{a_j} Y_j^\top (I + D W) Y_j .
\]
The speeds enter only through the positive factors $1 / a_j$, so it suffices to show that each quadratic form $Y_j^\top (I + D W) Y_j$ is positive for $Y_j \ne 0$.
The entries of $D W$ lie between $0$ and $c$.
Hence only products $Y_{ij} Y_{kj}$ of entries with opposite signs can make the form smaller than $\sum_i Y_{ij}^2$.
Suppose that $Y_j$ has $p$ positive entries with sum $P_j$ and $q$ negative entries whose absolute values sum to $Q_j$.
These products then reduce the form by at most $2 c P_j Q_j$, and by the Cauchy--Schwarz inequality,
\[
    2 c P_j Q_j \le c \sqrt{p q} \sum_i Y_{ij}^2 .
\]
Since $Y_{jj} = 0$, we have $p + q \le n - 1$ and hence $p q \le \lfloor (n - 1)^2 / 4 \rfloor$.
Thus areas shrink when $c$ is below the bound in \cref{thm:public}, and \cref{app:thm:public:proof} also covers the case of equality.

The examples with $c$ above the bound use two groups of households and one more household that adjusts more slowly than the others.
The groups have sizes $\lfloor (n - 1) / 2 \rfloor$ and $\lceil (n - 1) / 2 \rceil$, which makes $p q$ as large as possible.
When the speeds are equal, we can sum the quadratic forms over all $j$ before estimating them, and this gives the bound $3 / n$.

\paragraph{Other uses of these arguments.}
In some economic models, the best responses are not defined everywhere on the boundary, and the main task is to show that the argument for \cref{thm:plane} still applies.
For a contest between two players, we extend the best responses continuously to zero effort (\cref{thm:contest}).
In Lottery Blotto with two players and two battlefields, we show that the expenditures on each battlefield stay away from zero (\cref{cor:two}).
We also use \cref{thm:influence} for three users who each split their traffic between two parallel links, possibly a different pair for each user (\cref{sec:budget:route}), and Bendixson's criterion for a contest with several prizes (\cref{thm:lottery}).

\section{The Nash Gap}\label{sec:gap}

The arguments in \cref{sec:area} apply to players with scalar actions, or to dynamics that contract two-dimensional areas.
In this section, we use the Nash gap, which allows us to study actions of any dimension.
When a player moves toward her best response, her own gain from deviating decreases, but the moves of the other players can increase it.
We study two classes of games in which we can control this effect.
In socially concave games, the Nash gap decreases exponentially when the speeds are equal, and we determine how far this extends to different speeds.
We then apply these results to networks of bilateral conflicts.
In monotone games, the Nash gap can increase.
It decreases near an equilibrium if the game is strongly monotone, and it never increases if the players interact bilinearly.

To compare the gains before and after the players move, we use the function introduced by Nikaid\^o and Isoda~\cite{nikaido1955note}.
For a profile $x$ and a profile $y$ of deviations, let
\[
    \Psi(x, y) = \sum_i \lambda_i \big[u_i(y_i, x_{-i}) - u_i(x)\big]
\]
be the weighted sum of the gains that the players obtain at $x$ if each of them deviates alone from $x_i$ to $y_i$.
The term of player $i$ depends on $y$ only through $y_i$, so we can maximize each term separately.
Hence $G_\lambda(x) = \max_{y \in X} \Psi(x, y)$, and the maximum is attained exactly when every $y_i$ is a best response to $x_{-i}$.
If the game is socially concave with weights $\lambda_i$, then $\Psi(\cdot, y)$ is convex for every fixed $y$, since $\sum_i \lambda_i u_i$ is concave and each $u_i(y_i, x_{-i})$ is convex in $x_{-i}$.

\subsection{Socially Concave Games}\label{sec:gap:social}

Social concavity guarantees convergence for all positive speeds if there are two players, but only for equal speeds if there are more.

\begin{theorem}\label{thm:social}
The following statements hold for socially concave games.
\begin{enumerate}[label=(\roman*)]
\item In a game with weights $\lambda_i$, if all speeds equal $a$, then every trajectory satisfies
\[
    G_\lambda(x(t)) \le e^{-a t} G_\lambda(x(0)) .
\]
\item With two players, every trajectory converges to the set of Nash equilibria for all positive speeds.
If both utilities are Lipschitz continuous, the Nash gap is $O(e^{-\amin t / 2})$.
If both utilities are $C^2$ and uniformly strongly concave in the players' own actions, the trajectory converges to the unique Nash equilibrium $x^*$, the Nash gap is $O(e^{-\amin t})$, and $\|x(t) - x^*\|_2 = O(e^{-\amin t / 2})$.
\item For every $n \ge 3$ and all positive speeds that are not all equal, there is a strongly monotone, socially concave game with smooth utilities in which every player has a scalar action, the Nash equilibrium is unique and locally attracting, and there is an attracting periodic orbit.
\end{enumerate}
\end{theorem}

\paragraph{Equal speeds.}
Let $b$ be a profile of best responses to a profile $x$, and suppose that every player moves a fraction $\theta \in [0, 1]$ of the way toward her best response.
Since $\Psi(\cdot, b)$ is convex and $\Psi(b, b) = 0$,
\[
    \Psi((1 - \theta) x + \theta b, b) \le (1 - \theta) \Psi(x, b) = (1 - \theta) G_\lambda(x) .
\]
This bounds the weighted sum of the gains from deviating to $b$ after the move.
However, the Nash gap after the move is the maximum of $\Psi$ over all deviations, and $b$ need not be a best response to the new profile.
Thus the left side of this inequality is only a lower bound on the new Nash gap, whereas we need an upper bound.
We therefore apply convexity with the best responses at the \emph{end} of a short time interval instead of those at its start.

\begin{proof}[Proof of \cref{thm:social} for equal speeds]
Rescale time so that $a = 1$, and write $G_t = G_\lambda(x(t))$.
Let $b(t) = x(t) + \dot x(t)$ be the profile of best responses that the trajectory follows at time $t$, which is defined and measurable for almost every $t$.
For $0 < h \le t$, equation~\eqref{eq:average} gives $x(t) = e^{-h} x(t - h) + (1 - e^{-h}) \bar b_h(t)$, where $\bar b_h(t)$ is the average of $b(s)$ over $s \in [t - h, t]$ with weights proportional to $e^s$.
At almost every $t$, we have $G_t = \Psi(x(t), b(t))$.
Since $\Psi(\cdot, b(t))$ is convex and $\Psi(x(t - h), b(t)) \le G_{t - h}$, it follows that
\begin{equation}\label{eq:back}
    e^t G_t - e^{t - h} G_{t - h} \le (e^t - e^{t - h}) \Psi(\bar b_h(t), b(t)) .
\end{equation}
Fix $0 \le r < s$, divide inequality~\eqref{eq:back} by $h$, and integrate over $t \in [r + h, s]$.
As $h \to 0$, the left side tends to $e^s G_s - e^r G_r$, since $G_t$ is continuous in $t$.
By the Lebesgue differentiation theorem, $\bar b_h(t) \to b(t)$ for almost every $t$, so the integrand on the right tends to $e^t \Psi(b(t), b(t)) = 0$.
The integrand is bounded, so by dominated convergence the right side tends to zero.
Thus $G_s \le e^{-(s - r)} G_r$.
\end{proof}

The exponent $a$ cannot be improved.
For example, if a player has utility $u_i(x) = x_i$ on $[0, 1]$, her gain from deviating at time $t$ is $1 - x_i(t) = e^{-a t} (1 - x_i(0))$.

\paragraph{The distance to the equilibrium.}
\Cref{thm:social} bounds the gains from deviating, but the actions themselves can converge much more slowly, or not at all.
Without unique best responses, the players can keep moving even if the Nash gap is always zero.
For example, if all utilities are constant on the unit cube, every action is a best response, and players with unit speeds can switch at each integer time between moving toward zero and moving toward one.

If the best responses are unique, however, there is only one equilibrium, so every trajectory in parts~(i) and~(ii) of \cref{thm:social} converges to it.
To see this, we compare an equilibrium $x^*$ with an arbitrary profile $x$.
Let $z = (x + x^*) / 2$.
Since $\Psi(\cdot, z)$ is convex and $\Psi(z, z) = 0$, we have $\Psi(x, z) + \Psi(x^*, z) \ge 0$, and therefore
\[
    G_\lambda(x) \ge \Psi(x, z) \ge -\Psi(x^*, z)
    = \sum_i \lambda_i \big[u_i(x^*) - u_i(z_i, x^*_{-i})\big] .
\]
The right side is the weighted sum of the losses that the players incur at $x^*$ if each of them deviates alone from $x_i^*$ to $z_i$.
If the best responses are unique and $x \ne x^*$, this sum is positive, so $x$ is not an equilibrium.

If each utility is uniformly strongly concave in the player's own action, the same inequality bounds the distance to the equilibrium.
In that case, there is a constant $\mu > 0$ such that each player $i$ loses at least $\mu \|z_i - x_i^*\|_2^2 / 2 = \mu \|x_i - x_i^*\|_2^2 / 8$ by deviating from $x_i^*$ to $z_i$, so
\[
    G_\lambda(x) \ge \frac{\mu}{8} \sum_i \lambda_i \|x_i - x_i^*\|_2^2 .
\]
Hence the distance is $O(e^{-a t / 2})$ when all speeds equal $a$.
This exponent cannot be improved either.
For example, it is attained when two users with equal demands split their traffic between two links with the same affine delay (\cref{app:rates:linear}).

Without strong concavity, the distance to the equilibrium can decay much more slowly than the Nash gap, even if the best responses are unique.
Consider two players with actions $x, y \in [0, 1]$ and utilities
\[
    u_1(x, y) = -x y - \frac{x^2}{2}, \qquad
    u_2(x, y) = x y - \int_0^y e^{-1 / s} \dd s .
\]
The sum of the utilities is concave, and each utility is affine in the opponent's action, so the game is socially concave with unit weights.
The first player's best response is always zero, and the second player's best response to $x \in (0, e^{-1}]$ is $1 / \ln(1 / x)$.
Thus $(0, 0)$ is the unique equilibrium.
Let both speeds be one, and consider the initial profile $(e^{-1}, 1)$.
Then $x(t) = e^{-1 - t}$, so the second player's best response at time $t$ is $1 / (1 + t)$.
Her action starts at one and always moves toward her best response, which decreases over time, so $y(t) \ge 1 / (1 + t)$ for all $t$.
In contrast, the Nash gap is at most $e^{-t}$ times its initial value by \cref{thm:social}.

The actions can converge even more slowly.
Let $\rho$ be any continuous, strictly decreasing function on $[0, \infty)$ with $\rho(0) = 1$ and $\rho(t) \to 0$ as $t \to \infty$.
If we replace $e^{-1 / s}$ in $u_2$ by $e^{-1 - \rho^{-1}(s)}$, then the second player's best response at time $t$ is $\rho(t)$, and hence $y(t) \ge \rho(t)$.

\paragraph{Two players with different speeds.}
If the speeds differ, the proof for equal speeds fails, because the players no longer move by the same fraction.
Over the interval $[t - h, t]$, each player $i$ moves a fraction $1 - e^{-a_i h}$ of the way from $x_i(t - h)$ to an average of her best responses.
Since these fractions differ, $x(t)$ need not lie on the segment from $x(t - h)$ to the profile of averages, and we cannot use the convexity of $\Psi(\cdot, b(t))$ as in \eqref{eq:back}.
With two players, however, the maximum utility that a player can attain depends only on the action of her opponent, who moves at a single speed.
We therefore first bound these maxima, and then we show that the players' current utilities approach them.

We begin by normalizing the utilities.
Multiply each utility by its weight $\lambda_i$, so that the sum of the utilities is concave.
This sum is at most the sum of the two players' maximum utilities, which is convex, and the two sums agree at every Nash equilibrium.
Fix an equilibrium.
Then there is an affine function that lies between the two sums and agrees with both of them at this equilibrium.
It is the sum of an affine function of the first player's action and an affine function of the second player's action.
From each player's utility we subtract the part that depends on her opponent's action, which does not change her gains from deviating.
We can choose the constants such that the resulting utilities $U_1$ and $U_2$ satisfy, at every profile,
\[
    U_1 + U_2 \le 0, \qquad M_1 \ge 0, \qquad M_2 \ge 0,
\]
where $M_i$ is the maximum of $U_i$ over player $i$'s own action (\cref{app:thm:social:proof}).

We now bound the maxima.
Write $M_i(t)$ for the value of $M_i$ at time $t$, which depends only on the action of player $i$'s opponent $j$.
Over the interval $[t - h, t]$, player $j$ moves a fraction $1 - e^{-a_j h}$ of the way toward an average $\bar b_j$ of her best responses.
Since $U_i$ is convex in the opponent's action,
\[
    M_i(t) \le e^{-a_j h} M_i(t - h) + (1 - e^{-a_j h}) U_i(b_i(t), \bar b_j) .
\]
We divide this inequality by $a_j$, so that the last coefficient becomes $h + O(h^2)$ for both players.
We then add the two inequalities and let $h$ tend to zero as in the proof for equal speeds.
Since each $\bar b_j$ tends to $b_j(t)$, the function $L = M_1 / a_2 + M_2 / a_1$ decreases at a rate of at least
\[
    M_1(t) + M_2(t) - (U_1 + U_2)(b(t)) \ge M_1(t) + M_2(t) \ge \amin L(t) .
\]
Hence $L(t) \le e^{-\amin t} L(0)$, so both maxima are $O(e^{-\amin t})$.

It remains to show that the current utilities approach the maxima.
We start with the slower player, whom we number first, so that $a_1 = \amin < a_2$.
Consider the average of the past best responses of both players, with the weights that equation~\eqref{eq:average} assigns for the speed $a_1$, and include the initial actions.
For the first player, this average is her current action $x_1(t)$.
For the second player, we substitute $b_2 = x_2 + \dot x_2 / a_2$ and integrate by parts.
This shows that her average, which we denote by $\bar x_2$, consists of her current action $x_2(t)$ with weight $a_1 / a_2$ and an average of her past actions with the remaining weight.
We compare two bounds on the first player's utility $U_1(x_1(t), \bar x_2)$.

For the lower bound, recall that we dropped nonnegative terms when we bounded the rate at which $L$ decreases.
If we keep them, we obtain
\[
    \int_0^t e^{-a_1 (t - s)} \Big[-(U_1 + U_2)(b(s)) + \Big(1 - \frac{a_1}{a_2}\Big) M_1(s)\Big] \dd s \le e^{-a_1 t} L(0) .
\]
Thus the average of $U_1 + U_2$ over the past best responses is at least $-C e^{-a_1 t}$ for some constant $C$.
Since $U_1 + U_2$ is concave and both players' averages use the same weights, the same bound holds for $U_1 + U_2$ at the profile $(x_1(t), \bar x_2)$, with a larger constant.
The second player's utility at this profile is at most $M_2(t)$, because the first player plays $x_1(t)$.
Hence $U_1(x_1(t), \bar x_2) \ge -C' e^{-a_1 t}$ for some constant $C'$.

For the upper bound, we use that $U_1$ is convex in the second player's action.
Hence $U_1(x_1(t), \bar x_2)$ is at most $a_1 / a_2$ times the current utility $U_1(x(t))$, plus a weighted average of the values $U_1(x_1(t), x_2(s))$ against the past actions.
Each of these values is at most $M_1(s)$, and by the preceding integral bound, the average of $M_1(s)$ is $O(e^{-a_1 t})$.
Together, the two bounds show that $U_1(x(t))$ is at least $-C'' e^{-a_1 t}$ for some constant $C''$.
Thus the slower player's gain $M_1(t) - U_1(x(t))$ is $O(e^{-a_1 t})$.

For the faster player, we return to a short interval of length $h$.
We compare her action at the end of the interval with the action that she would have reached by moving only the same fraction of the way as the slower player.
For the common fraction we use the concavity of $U_1 + U_2$, and for the rest of her movement we use the concavity of $U_2$ in her own action.
Summing over the intervals, we obtain a bound on the Nash gap of order
\[
    \frac{e^{-\amin t}}{h} + \omega(C h) ,
\]
where $\omega$ is a modulus of continuity of the normalized utilities and $C$ is a constant.
The first term arises because, in each interval, we bound the slower player's gain from her own movement by her entire gain from best responding.
The second term accounts for the changes of the actions within an interval.
With $h = e^{-\amin t / 2}$, both terms tend to zero, and if the utilities are Lipschitz continuous, both are $O(e^{-\amin t / 2})$.

We can improve the first term, since the slower player moves only a small fraction of the way toward her best responses in each interval.
Suppose that her utility is $C^2$ and uniformly strongly concave in her own action.
We then show that her gain from this movement is proportionally small, which cancels the factor $1 / h$ and gives a Nash gap of $O(e^{-\amin t})$.
The same holds if her utility is a polynomial in her own action whose degree is bounded independently of her opponent's action, even when she has several best responses.
In both cases, we need no additional assumption on the faster player's utility (\cref{app:thm:social:proof}).

With a third player, convergence can fail even for an arbitrarily small difference in speeds.
We explain the construction in \cref{sec:failure:social}.

\paragraph{How different can the speeds be?}
In the counterexamples for \cref{thm:social}, the utilities change as the speeds get closer.
For a fixed game, we can bound the differences in speeds that still guarantee convergence.
The bound depends on how much the curvature of each player's utility in her own action varies between profiles.

\begin{theorem}\label{thm:social:robust}
Consider a socially concave game with $C^2$ utilities that are uniformly strongly concave in the players' own actions.
Fix $\kappa \ge 1$ and suppose that for every player $i$, every $d \in \operatorname{span}(X_i - X_i)$, and all $x, y \in X$,
\[
    -d^\top \nabla^2_{ii} u_i(x) d \le \kappa \big(-d^\top \nabla^2_{ii} u_i(y) d\big).
\]
Let $R = \amax / \amin$.
If
\begin{equation}\label{eq:social:ratio}
    (\kappa - 1) (R - 1)^2 \le R,
\end{equation}
then every trajectory converges to the unique Nash equilibrium.
Both the distance to the equilibrium and the Nash gap decay exponentially.
\end{theorem}

For example, if the Hessian of each utility in the player's own action is constant, we can take $\kappa = 1$, and every trajectory converges for all positive speeds.
The Hessians of different players can be very different.
If the curvature in each direction varies by a factor of at most two, the fastest player can be up to $(3 + \sqrt 5) / 2 \approx 2.6$ times as fast as the slowest.
The bound \eqref{eq:social:ratio} is sharp if we allow the dimensions of the action spaces to vary (\cref{thm:social:sharp}).

The proof for equal speeds compares the current profile with the profile of best responses.
Here we let the fastest players move all the way to their best responses and the other players only a fraction of the way, in proportion to their speeds.
Let $r_i = a_i / \amax$ and $d_i = b_i - x_i$.
The profile $y$ with $y_i = x_i + r_i d_i$ is feasible, and since $\dot x_i = \amax r_i d_i$, it lies in the direction in which the dynamics move.
We also use the fractions $r_i$ to weight the players' gains in the Nash gap.
With these choices, social concavity bounds the derivative of the weighted Nash gap by a sum of terms, one for each player.
The term of player $i$ depends only on the curvature of her own utility in the direction $d_i$.

To see where condition~\eqref{eq:social:ratio} comes from, consider one player and omit the index $i$.
Let $f(s)$ be her utility when she moves a fraction $s \in [0, 1]$ of the way from her action to her best response and the other players do not move.
Then $H(s) = -f''(s)$ is the curvature of her utility along this segment.
Let $M$ be the smallest curvature in the same direction $d$ at any profile, i.e., the minimum of $-d^\top \nabla^2_{ii} u_i(w) d$ over $w \in X$, so that $M \le H(s) \le \kappa M$.
If her best response is an interior point, her term equals $\amax r$ times
\[
    \int_0^1 (1 - r - s) H(s) \dd s - \frac{1 - r}{2} M .
\]
If her best response lies on the boundary, this is an upper bound.
The factor $1 - r - s$ is positive for $s < 1 - r$ and negative for $s > 1 - r$.
Hence the integral is largest if the curvature is $\kappa M$ up to $s = 1 - r$ and $M$ thereafter, which gives the upper bound
\[
    -\frac{1}{2} \big[r - (\kappa - 1) (1 - r)^2\big] M .
\]
This bound is nonpositive if $(\kappa - 1) (1 - r)^2 \le r$.
The condition is most restrictive for the slowest player, for whom $r = 1 / R$, and there it becomes \eqref{eq:social:ratio}.

If the inequality in \eqref{eq:social:ratio} is strict, the weighted Nash gap decreases at a rate proportional to its value.
In the case of equality, the upper bound could be zero only if the curvature jumped from $\kappa M$ to $M$ at one point of the segment, which is impossible for a $C^2$ utility.
A compactness argument then gives exponential decay in this case as well.
\Cref{app:thm:social:robust:proof} contains the details.

\subsection{Networks of Bilateral Conflicts}\label{sec:gap:conflict}

Consider a graph whose vertices are the players and whose edges represent bilateral contests~\cite[Section~4.1]{ewerhart2020fictitious}.
Each player chooses one action, possibly a vector, which affects all her contests.
For example, the effort that a candidate puts into preparing for a series of debates can improve her chances against several opponents.
For neighbors $i$ and $j$, let $p_{ij}(x_i, x_j)$ be the probability that $i$ defeats $j$, so that $p_{ij}(x_i, x_j) + p_{ji}(x_j, x_i) = 1$.
Let $v_{ij} > 0$ be the value of winning to player $i$, which we call her \emph{stake} in this contest.
The two players may have different stakes $v_{ij}$ and $v_{ji}$ in the same contest.
If the action $x_i$ costs $c_i(x_i)$, the utility of player $i$ is
\[
    u_i(x) = \sum_{j \sim i} v_{ij} p_{ij}(x_i, x_j) - c_i(x_i).
\]
We assume that each $p_{ij}(x_i, x_j)$ is concave in $x_i$, that the costs are convex, and that all these functions are continuously differentiable.
Since $p_{ij} = 1 - p_{ji}$, each winning probability is then convex in the opponent's action.

For which stakes and speeds is convergence guaranteed, whatever the winning probabilities and the costs are?
The answer depends on the cycles and on the paths of length two in the graph.

\begin{theorem}\label{thm:conflict}
Fix the graph, the stakes, and the speeds.
Every trajectory of every game of this form converges to the set of Nash equilibria if and only if both of the following conditions hold.
\begin{enumerate}[label=(\roman*)]
\item On each cycle of the graph, the product of the stakes in one direction equals the product in the reverse direction.
\item For each path $i, j, k$ of length two, $a_i = a_k$.
\end{enumerate}
If either condition fails, there is a game of this form in which each player chooses a vector in $\R^2$, the Nash equilibrium is unique, and there is an attracting periodic orbit.
\end{theorem}

We first show that the two conditions guarantee convergence.
By condition (i), there are positive weights $\lambda_i$ with $\lambda_i v_{ij} = \lambda_j v_{ji}$ for every edge $\{i, j\}$.
Indeed, we can choose the weights successively along a spanning tree of each connected component, and condition (i) ensures that they also satisfy the equation on the remaining edges.
With these weights, the utilities that two neighbors obtain from their contest sum to a constant.
Hence the weighted sum of all utilities is a constant minus a weighted sum of convex costs.
Since each winning probability is convex in the opponent's action, the game is socially concave.

By condition (ii), any two players connected by a walk of even length have the same speed.
Therefore, on each connected component of the graph, either all speeds are equal or the component is bipartite and the players on each side have a common speed.
In the first case, \cref{thm:social} gives convergence.
In the second case, we combine the players on each side into a single player whose utility is the weighted sum of the utilities of its members.
There are no contests between players on the same side.
Hence for fixed actions of the other side, the combined player maximizes her utility exactly when each member maximizes her own.
The resulting game has two players, is socially concave, and each of its players moves at a single speed, so \cref{thm:social} again gives convergence.
\Cref{app:thm:conflict:proof} constructs the counterexamples, with a separate construction for each of the two conditions.

Ewerhart and Valkanova~\cite[Proposition~2]{ewerhart2020fictitious} prove that continuous-time fictitious play converges to the set of equilibria in such networks with finite action sets if the stakes are equal on each edge or the graph is acyclic.
In the acyclic case, they also choose weights along each tree, and condition (i) characterizes when such weights exist on a general graph.
They also give an example of a triangle with heterogeneous stakes and a unique equilibrium in which fictitious play does not converge~\cite[Example~2]{ewerhart2020fictitious}.
In fictitious play, all players adjust at the same speed.
Our dynamics can have an attracting periodic orbit even on a path with just two contests, if its two endpoints adjust at different speeds.

\subsection{Monotone Games}\label{sec:gap:monotone}

If a game is monotone but not socially concave, the Nash gap need not decrease, even when the speeds are equal.
To see what can go wrong, we bound its derivative in terms of the Jacobian of the negative pseudo-gradient $F$ defined in \cref{sec:model:structure}.
To simplify the notation, we absorb the positive weights into the utilities, so that $F_i = -\nabla_i u_i$.
Assume for now that the utilities are twice continuously differentiable and that each player has a unique best response $b_i$.
Write $d_i = b_i - x_i$ for the displacement of player $i$ toward her best response and $z_i = a_i d_i$ for her velocity.
We use the Nash gap $G_a = \sum_i a_i g_i$ with the speeds as weights.
Let $d^{(i)}$ be the profile of displacements that equals $d_i$ for player $i$ and zero for all other players.
Then along a trajectory,
\begin{equation}\label{eq:rows}
    \dot G_a \le -\sum_{i, j} z_i^\top
    \left(\int_0^1 D_j F_i(x + \theta d^{(i)}) \dd \theta\right) z_j .
\end{equation}
To see this, consider the derivative of $a_i g_i$.
By the envelope theorem, the change in player $i$'s best response does not contribute to it.
The moves of the other players contribute the terms with $j \ne i$, which we obtain by integrating the mixed second derivatives of $u_i$ along the deviation from $x_i$ to $b_i$.
Player $i$'s own move contributes $a_i F_i(x)^\top z_i$.
The optimality of $b_i$ gives $F_i(x + d^{(i)})^\top z_i \le 0$, so this contribution is at most $a_i (F_i(x) - F_i(x + d^{(i)}))^\top z_i$, which is the term with $j = i$.

Suppose that the game is strongly monotone, so that $z^\top DF(x) z \ge \mu \|z\|^2$ at every profile $x$.
If all the integrals in \eqref{eq:rows} were taken along the same segment, the right side would be at most $-\mu \|z\|^2$.
However, the terms of player $i$ are integrated along the segment from $x$ to $x + d^{(i)}$, on which only she deviates.
These segments differ across players, so the rows of the Jacobian are evaluated at different profiles, and the sum can have either sign.

There are two cases in which this problem does not arise.
Near an equilibrium, all the segments are short, so the sum is close to $z^\top DF(x) z$ and strong monotonicity gives local convergence.
If the players interact bilinearly, the mixed second derivatives are constant, and we can evaluate every row along the same segment.

\begin{theorem}\label{thm:rosen}
Suppose that the utilities are twice continuously differentiable and the game is strongly monotone.
Then for all positive speeds, the unique Nash equilibrium is locally asymptotically stable, even if it lies on the boundary of $X$.
For trajectories starting sufficiently close to it, both the distance to it and the Nash gap decay exponentially.
Suppose next that each player's utility has the form
\[
    u_i(x) = x_i^\top \Big(q_i + \sum_{j \ne i} A_{ij} x_j\Big) - c_i(x_i),
\]
where each cost function $c_i$ is twice continuously differentiable.
If the game is strictly monotone, then for all positive speeds every trajectory converges to the unique Nash equilibrium.
If the game is strongly monotone, both the distance to the equilibrium and the Nash gap decay exponentially from every initial profile.
\end{theorem}

We prove the theorem in \cref{app:thm:rosen:proof}.
If the game with bilinear interactions is only strictly monotone, the Nash gap is nonincreasing, but this alone does not rule out a positive limit.
On the limit set we therefore use a second function,
\[
    \sum_i \frac{1}{a_i} \big[c_i(e_i) - c_i(x_i) - \nabla c_i(x_i)^\top (e_i - x_i)\big] ,
\]
which measures how far the players are from the equilibrium $e$ in terms of their costs.
Along every trajectory in the limit set, this function decreases strictly except at the equilibrium, so the limit set consists of the equilibrium alone.

If the interactions are not bilinear, strong monotonicity does not suffice for convergence.
In \cref{sec:failure:rosen} we construct strongly monotone games with three players and scalar actions that have attracting periodic orbits.

\paragraph{Local convergence without strong monotonicity.}
For local convergence, \cref{thm:rosen} requires strong monotonicity only in a neighborhood of the equilibrium.
If the game is only strictly monotone, the symmetric part of the Jacobian of $F$ at the equilibrium is positive semidefinite, but it can be singular.
The next result shows that a kernel of dimension one does not prevent local convergence.
All derivatives are relative to the affine hulls of the action sets.

\begin{theorem}\label{thm:null}
Suppose that $F$ is monotone and the utilities are twice continuously differentiable.
At a Nash equilibrium $e$, suppose that the Hessian of each player's utility in her own action is negative definite and that
\[
    \dim \ker \sym DF(e) \le 1 .
\]
Then for all positive speeds, $e$ is stable and every trajectory starting sufficiently close to $e$ converges to a Nash equilibrium.
In fact, for a constant $C$ independent of the starting point in this neighborhood,
\[
    \int_0^\infty \|\dot x(t)\| \dd t \le C \|x(0) - e\| .
\]
If $DF$ is locally Lipschitz, the Nash gap is $o(t^{-2})$ on each such trajectory.
\end{theorem}

If the game is strictly monotone, the limit is $e$, since there is no other equilibrium.
The theorem also applies when some constraints bind at $e$.
With two players, the condition on the kernel follows from the condition on the Hessians if one of the players has a scalar action.
Indeed, a kernel of dimension two would contain a nonzero vector whose scalar coordinate is zero, and this is impossible because the Hessian of the other player's utility in her own action is negative definite.

To see the role of the kernel, consider a time at which the Nash gap decreases slowly compared with its size.
Near $e$, inequality~\eqref{eq:rows} then implies that the quadratic form of $\sym DF(e)$ is small at the velocity $\dot x$, compared with $\|\dot x\|^2$.
If the kernel is trivial, this is impossible.
If the kernel is a line, the velocity must be almost parallel to it.
We then use a weighted squared distance from $e$ as a second function.
If the displacement $x - e$ is not close to the kernel, monotonicity implies that this distance decreases.
If it is close to the kernel, the displacement and the velocity are almost parallel, and monotonicity and the optimality of the best responses rule out that the players move away from $e$.
Hence they move toward $e$, and the distance decreases as well.
In \cref{app:null} we combine the two functions to bound the length of the trajectory.

If the kernel has dimension two, the velocity can instead be perpendicular to the displacement, and the trajectory can rotate around $e$.
In this case the conclusion can fail.
Three players with scalar actions can have an unstable equilibrium in a strictly monotone game, even if each utility is uniformly strongly concave in the player's own action.
With two players and two-dimensional actions, there can be attracting periodic orbits arbitrarily close to the equilibrium (\cref{thm:cycle:strict}).

The dimension of the kernel also affects the rate of convergence.
Consider a strictly monotone game with bilinear interactions, in which every trajectory converges by \cref{thm:rosen}.
Suppose that the actions are scalar and that the costs are polynomials with positive second derivatives at the equilibrium.
With two players, the Nash gap is then $o(t^{-2})$.
With three players, it can decay as slowly as $t^{-\delta}$ for an arbitrarily small $\delta > 0$ (\cref{app:rates:null}).

\paragraph{A test for convergence in a given game.}
If a game is monotone but not strictly monotone, the Nash gap may tend to a positive limit instead of zero.
For the two classes of games below, we show that convergence can fail only if the game admits a particularly simple periodic trajectory.
Moreover, one can test for such a trajectory using just three action profiles.

Consider utilities of the form
\begin{equation}\label{eq:spectrum:utility}
    u_i(x) = x_i^\top P_i(x_{-i}) - c_i(x_i) - \psi_i(x_i) .
\end{equation}
The cost of player $i$ has two parts.
The function $c_i$ is twice continuously differentiable and convex, and $\psi_i$ is continuous and convex but need not be smooth.
We assume that their sum is strictly convex.
Write $P = (P_i)_i$, $c(x) = \sum_i c_i(x_i)$, and $D_i(x_i) = \nabla^2 c_i(x_i)$.
We also assume that $F = \nabla c - P$ is monotone, so the game is already monotone before we add the functions $\psi_i$.
We consider two classes of such games.
\begin{enumerate}[label=(\roman*)]
    \item The players interact bilinearly, i.e., $P(x) = q + A x$ with zero diagonal blocks $A_{ii}$.
    \item The functions $P_i$ are Lipschitz continuous and the smooth costs are quadratic, i.e., $c_i(x_i) = x_i^\top D_i x_i / 2$ with $D_i$ positive semidefinite.
\end{enumerate}
In both classes, the best responses are unique and continuous.
We use coordinates in the affine hull of each action set and let $\psi_i = +\infty$ outside $X_i$, so that the subgradients of $\psi_i$ incorporate the constraints.

\begin{theorem}\label{thm:spectrum}
For a game with utilities~\eqref{eq:spectrum:utility} in class (i) or (ii), fix positive speeds.
The following are equivalent.
\begin{enumerate}[label=(\alph*)]
\item Some trajectory fails to converge to a single Nash equilibrium.
\item For a Nash equilibrium $\bar x$, a frequency $\omega > 0$, and linearly independent vectors $u, v$, the dynamics have the trajectory
\[
    x(t) = \bar x + u \cos(\omega t) + v \sin(\omega t).
\]
\item There are three affinely independent feasible profiles $x^0, x^1, x^2$ and $\lambda > 0$ such that, with $j$ taken modulo three,
\begin{equation}\label{eq:spectrum:three}
    -F_i(x^j) - \frac{\lambda}{a_i} D_i(x_i^0) (x_i^{j+1} - x_i^{j-1})
    \in \partial \psi_i(x_i^j)
    \qquad \text{for all } i, j .
\end{equation}
\end{enumerate}
If these conditions hold, there are sinusoidal trajectories of arbitrarily small amplitude around one equilibrium.
\end{theorem}

To apply condition (c), we need not know an equilibrium or guess which constraints bind along a trajectory.
For example, if there are no additional costs $\psi_i$ and the three profiles are interior, the expressions on the left of \eqref{eq:spectrum:three} must all be zero.
At boundary profiles, they can be outward normals.

Condition (c) arises as follows.
On a sinusoidal trajectory, take three points that are a third of a period apart.
At each of them, the velocity is $\omega / \sqrt 3$ times the difference between the next point and the previous one.
Conversely, for any three affinely independent profiles there is an affine vector field on their plane that vanishes at their centroid and has the value $\lambda (x^{j+1} - x^{j-1})$ at each $x^j$.
Its trajectories are ellipses around the centroid.
To prove that (c) implies (b), we show that on a sufficiently small ellipse these velocities are those of the best-response dynamics.
In other words, we show that $b_i = x_i + \dot x_i / a_i$ is the best response of player $i$, i.e.,
\[
    P_i(x_{-i}) - \nabla c_i(b_i) \in \partial \psi_i(b_i).
\]
When $c_i$ is quadratic, the left side equals $-F_i(x) - D_i \dot x_i / a_i$.
At the three given profiles, this is the expression in \eqref{eq:spectrum:three}.
However, \eqref{eq:spectrum:three} only says that it is a subgradient of $\psi_i$ at the current action, whereas we need a subgradient at the proposed best response.

This difference does not matter, because monotonicity must hold with equality between the three profiles.
Let $\zeta^j$ be the vector of subgradients in \eqref{eq:spectrum:three}, and let $H = \diag(D_i(x_i^0) / a_i)$.
Summing the monotonicity inequalities for the three pairs gives
\[
    0 \le \sum_{j < k} \langle F(x^j) + \zeta^j - F(x^k) - \zeta^k, x^j - x^k \rangle
    = -3 \lambda \sum_j \langle H (x^{j+1} - x^{j-1}), x^j \rangle = 0 .
\]
The last sum vanishes because $H$ is symmetric, so each term $\langle H x^{j+1}, x^j \rangle$ cancels with the same term in the opposite order.
Since $F$ and each $\partial \psi_i$ are monotone, equality holds for each pair, separately for $F$ and for every player's subgradients.
Consequently, the affine function that supports $\psi_i$ at $x_i^j$ with slope $\zeta_i^j$ agrees with $\psi_i$ on the whole triangle spanned by $x_i^0$, $x_i^1$, and $x_i^2$.
Thus $\zeta_i^j$ is a subgradient at every point of this triangle, and if the ellipse is small enough, the triangle contains the proposed best responses.
\Cref{app:thm:spectrum:proof} extends the argument from the three given profiles to all points of the ellipse, to costs $c_i$ that are not quadratic, and to nonlinear functions $P$.

\begin{figure}[htbp]
\centering
\begin{tikzpicture}[x=1.25cm,y=1.25cm,font=\small,>=Stealth]
\coordinate (p0) at (1.7,0);
\coordinate (p1) at (-.504,1.169);
\coordinate (p2) at (-1.196,-1.169);
\fill[navy!5] (p0)--(p1)--(p2)--cycle;
\draw[navy] (p1)--(p0)--(p2);
\draw[very thick,sea,->] (p2)--(p1);
\draw[navy,dashed,domain=0:360,samples=121,variable=\t]
   plot ({1.7*cos(\t)+.4*sin(\t)},{1.35*sin(\t)});
\draw[very thick,sea,->] (p0)--++(.29,.98);
\fill (p0) circle(1.7pt) node[right] {$x^0$};
\fill (p1) circle(1.7pt) node[above left] {$x^1$};
\fill (p2) circle(1.7pt) node[below left] {$x^2$};
\fill (0,0) circle(1.5pt) node[below] {$\bar x$};
\begin{scope}[xshift=6.9cm]
\filldraw[fill=navy!5,draw=navy] (2,0)--(-1.277,1.342)--(-.723,-1.342)--cycle;
\node[right] at (2,0) {$x_i^0$};
\node[left] at (-1.277,1.342) {$x_i^1$};
\node[left] at (-.723,-1.342) {$x_i^2$};
\draw[navy,thick,domain=0:360,samples=101,variable=\t]
   plot ({.28*(2*cos(\t)-.32*sin(\t))},{.28*1.55*sin(\t)});
\draw[rust,dashed,domain=0:360,samples=101,variable=\t]
   plot ({.4374*(2*cos(\t)-.32*sin(\t))},{.4374*1.55*sin(\t)});
\fill (0,0) circle(1.5pt) node[below] {$\bar x_i$};
\draw[thick,sea,->] (.56,0)--(.452,.521);
\fill[navy] (.56,0) circle(1.7pt);
\draw[navy,thin] (.56,0)--(1.05,-.3) node[below right] {$x_i(t)$};
\fill[rust] (.452,.521) circle(1.7pt);
\draw[rust,thin] (.452,.521)--(.85,1.02) node[above] {$b_i(t)$};
\end{scope}
\end{tikzpicture}
\caption{The three profiles in \cref{thm:spectrum}.
On the left, the tangent to the ellipse at $x^0$ is parallel to $x^1 - x^2$.
On the right, we project the triangle onto one player's action space and shrink the ellipse about its center.
The solid ellipse gives her actions, and the dashed ellipse gives her best responses.
Both stay in the projected triangle.}\label{fig:three}
\end{figure}
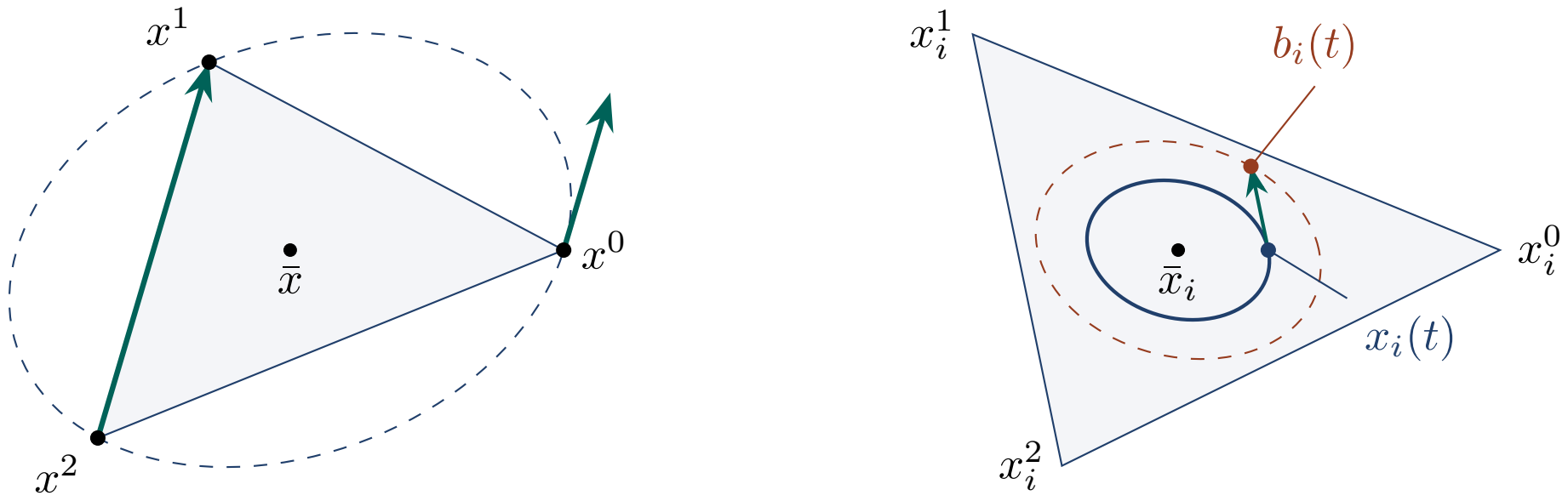

\Cref{fig:three} illustrates the construction.
The arrow from a player's action to her best response is her velocity divided by her speed.
A slower player needs a longer arrow for the same velocity, so we may need to shrink the ellipse further.

It remains to explain why (a) implies (c).
Consider a trajectory that does not converge to a single equilibrium.
Its Nash gap with weights $a_i$ is nonincreasing and hence has a limit.
If this limit were zero, every limit point would be an equilibrium, and a second function that measures the distance from one of them would show that the trajectory converges to it.
Thus the limit is positive.
Along complete trajectories in the limit set, the Nash gap is then constant, so monotonicity holds with equality.
We use this to find a compact subset $K$ of the limit set, made up of complete trajectories, on which the distance between any two trajectories remains constant over time in a weighted norm.
Hence the dynamics act on $K$ as isometries, and every trajectory in $K$ is a constant plus a finite sum of sinusoids.

To isolate one frequency $\omega > 0$ of such a trajectory $x$, we average $x(t + s)$ over $0 \le s \le T$ with weights proportional to $1 + \cos(\omega s)$.
As $T \to \infty$, only the constant and half of the component with frequency $\omega$ remain.
Since monotonicity holds with equality on $K$, the conditions on the subgradients survive the averaging.
Three equally spaced points of the averaged trajectory are then the profiles in (c).

\paragraph{Rates with a continuum of equilibria.}
For quadratic games on polytopes, the test in \cref{thm:spectrum} gives not only convergence to a single equilibrium but also an exponential rate.
Consider utilities of the form~\eqref{eq:spectrum:utility} with bilinear interactions $P(x) = q + A x$ and constant positive definite matrices $D_i$, and suppose that $F = \nabla c - P$ is monotone.
Suppose also that the action sets are polytopes and that each $\psi_i$ is polyhedral, i.e., the maximum of finitely many affine functions on the player's action set.

\begin{corollary}\label[corollary]{cor:pa}
In this setting, if the three profiles in \cref{thm:spectrum}(c) do not exist, there are constants $C, \gamma > 0$ depending only on the game, speeds, and utility units such that every trajectory has a limit $e$ satisfying
\[
    \|x(t) - e\| \le C e^{-\gamma t} \dist(x(0), \NE), \qquad
    R(x(t)) \le C e^{-\gamma t} R(x(0)).
\]
Here $\NE$ is the set of Nash equilibria and $R$ is the largest gain from a unilateral deviation in fixed utility units, as in \eqref{eq:rates:units}.
\end{corollary}

The distance on the right is to the closest equilibrium, which need not be the limit $e$.
To prove the result, we use that the best responses are piecewise affine.
Near an equilibrium, doubling a small displacement therefore doubles the velocity.
For an isolated equilibrium, such homogeneity turns asymptotic stability into exponential stability, as in Shen, Han, and Pang~\cite[Theorem~6.3]{shen2010switching}.
With a continuum of equilibria, there is a difficulty.
The closest equilibrium can be much closer than the equilibrium around which we know that the dynamics are homogeneous.
\Cref{app:rates:pa} gives a general argument for this case.

\paragraph{Networks of strategic substitutes.}
When the actions are scalar and the smooth costs are quadratic, the test in \cref{thm:spectrum} leads to a condition on the network of interactions.
Consider again bilinear interactions $P(x) = q + A x$, let $D_i > 0$ be the constant second derivative of $c_i$, and write $D = \diag(D_1, \ldots, D_n)$.
The functions $\psi_i$ need no longer be polyhedral.
The assumption that $F = \nabla c - P$ is monotone becomes
\begin{equation}\label{eq:weak}
    Q = D - (A + A^\top)/2 \succeq 0 .
\end{equation}
Suppose that $A_{ij} \le 0$ for all $i \ne j$, so that the actions are strategic substitutes in the sense of \cref{sec:area:order}.
Fix an undirected graph, and allow $A_{ij}$ and $A_{ji}$ to be nonzero only if $\{i, j\}$ is an edge.
\begin{corollary}\label[corollary]{cor:graph}
Fix an undirected graph and positive speeds.
Every trajectory of every such game that satisfies condition~\eqref{eq:weak} converges to a point if and only if the graph is bipartite.
\end{corollary}

To see why, suppose that some trajectory does not converge to a point, so by \cref{thm:spectrum} there is a sinusoidal trajectory.
The Nash gap with weights $a_i$ decreases at a rate of at least $z^\top Q z$ at the velocity $z = \dot x$.
On a sinusoidal trajectory, the gap returns to its initial value after every period, so the velocity must always stay in the kernel of $Q$.
On a bipartite graph, we reverse the signs of the actions of the players on one side, which makes all interactions nonnegative.
By the Perron--Frobenius theorem, the kernel of $Q$ then has dimension at most one on each connected component of the graph of nonzero interactions.
This leaves no room for the rotation of a sinusoidal trajectory.
On an odd cycle, in contrast, we can choose the symmetric part of $A$ such that $Q$ has a two-dimensional kernel, and the skew-symmetric part such that it produces a rotation in this kernel for the prescribed speeds.
\Cref{app:cor:graph:proof} gives the details.

The same reasoning applies to actions that are vectors.
For given matrices $A$ and $D_i$ and given speeds, \cref{prop:subspaces} characterizes when every trajectory of every game of this form converges to a point, by a condition on subspaces of dimension at most two for each player.
In particular, every trajectory converges to a point if the skew-symmetric part of $A$ vanishes as a bilinear form on the kernel of $Q$.

\paragraph{Other uses of these arguments.}
In congestion games with common delays, the Nash gap can increase, but we can add a correction for each resource that restores the decrease when the speeds are equal (\cref{thm:loads}).
The test in \cref{thm:spectrum} gives the exact condition for convergence when the delays are affine and depend on the user (\cref{thm:affine}).
We also use the Nash gap for contests with general impact functions (\cref{thm:units}) and for Lottery Blotto when the players nearly agree on the relative values of the battlefields or when their budgets are small (\cref{sec:budget:proportional,sec:gap:small}).

\section{A Lyapunov Function Based on Spherical Inversion}\label{sec:inv}

In this section, we study aggregative games, in which each player responds to the sum of the other players' actions.
When the players adjust at different speeds, it is difficult to find a quantity that moves in a predictable direction.
Consider, for example, a firm that cares about the total output of its industry and its own market share.
If the other firms expand their production faster, the firm's market share can fall even as the total output rises.
Moreover, whether the total output rises or falls can depend on the speeds.
We construct a Lyapunov function that accounts for both quantities by asking how far a firm would want to move if its share and the total output changed \emph{in the same proportion}.

This function is nonincreasing for all positive speeds if the best responses satisfy two monotonicity conditions.
These conditions allow a best response to be increasing over some ranges of the other players' total action and decreasing over others.
\Cref{sec:inv:slopes} contains the construction.
In \cref{sec:inv:additive} we modify it for best responses with bounded slopes, and in \cref{sec:inv:contest} we apply it to Tullock contests and the Kelly mechanism.

\subsection{Best Responses in Aggregative Games}\label{sec:inv:slopes}

Suppose that each player chooses an action $x_i \ge 0$, and let $S = \sum_j x_j$ and $s_i = S - x_i$.
In the theorem below, a continuous function $b_i$ of $s_i$ describes the best responses that player $i$ follows along a given trajectory.
Where the player has a unique best response to $s$, we take $b_i(s)$ to be this best response.
At a value that $s_i$ does not reach at any finite time, the player may have no best response, as at $s_i = 0$ in a contest.
There we extend $b_i$ continuously, and we use the extension only in the analysis of the limit.

\begin{theorem}\label{thm:inv}
Fix positive speeds, and consider a bounded trajectory of equation~\eqref{eq:br} along which $S$ is bounded away from zero after some time.
For each player $i$, let $I_i \subseteq [0, \infty)$ be a compact interval that contains $s_i(t)$ for all sufficiently large $t$, and let $b_i$ be a continuous nonnegative function on $I_i$ such that the best response that player $i$ follows is $b_i(s_i(t))$ at almost every sufficiently large time $t$.
Suppose that for every player $i$,
\begin{equation}\label{eq:slopes}
    s + b_i(s)\ \text{is nondecreasing}
    \quad\text{and}\quad
    b_i(s) / s\ \text{is nonincreasing}
    \qquad\text{for } s \in I_i,\ s > 0 .
\end{equation}
Then the trajectory converges to a profile $x^*$ with $x_i^* = b_i(s_i^*)$ for every player $i$, where $s_i^* = \sum_{j \ne i} x_j^*$.
If $b_i(s_i^*)$ is a best response for every player $i$, then $x^*$ is a Nash equilibrium.
\end{theorem}

The two conditions in \eqref{eq:slopes} have a simple interpretation.
When the other players increase the sum of their actions by $h > 0$, the best response of player $i$ decreases by at most $h$.
When they multiply the sum of their actions by $c > 1$, her best response is multiplied by at most $c$.
For example, suppose that player $i$ has the utility $v x_i / S - x_i$, as in a Tullock contest with a prize of value $v$.
Her best response to $s > 0$ is $b_i(s) = \max\{\sqrt{v s} - s, 0\}$.
It first increases and then decreases, but $s + b_i(s) = \max\{\sqrt{v s}, s\}$ is increasing and $b_i(s) / s = \max\{\sqrt{v / s} - 1, 0\}$ is nonincreasing.
In general, the conditions allow the best response to change from increasing to decreasing many times as $s$ grows.

The two conditions can also be stated in terms of the total and the optimal share of player $i$.
The first says that the total $s + b_i(s)$ that results when player $i$ plays her best response to $s$ is nondecreasing in $s$.
The second says that her optimal share $b_i(s) / (s + b_i(s))$ of this total is nonincreasing in $s$.
Cornes and Hartley~\cite{cornes2005geometry} analyze aggregative games through this optimal share.
When $s + b_i(s)$ is strictly increasing, the optimal share is a function of the total, which they call the share function of player $i$.
Their setting has a single best response to every positive $s$, and a single best response or none to $s = 0$.
In this setting, with continuous best responses, the two conditions, imposed for all $s > 0$, are equivalent to their weak regularity~\cite[Definition~7.1]{cornes2005geometry}.
Their regularity requires in addition that $s + b_i(s)$ be strictly increasing and that the share function be strictly decreasing where it is positive~\cite[Definition~3.4 and Proposition~3.1]{cornes2005geometry}.
If every player is regular, there is at most one Nash equilibrium with positive total action, and Cornes and Hartley characterize when such an equilibrium exists~\cite[Theorem~3.6]{cornes2005geometry}.
Weak regularity allows a continuum of equilibria, with the same total $S$ but different shares or with the same shares but different totals~\cite[Section~7]{cornes2005geometry}.
Even then, every trajectory that satisfies the assumptions of \cref{thm:inv} converges to a single profile.
If the utilities are continuous, this profile is a Nash equilibrium, since each $b_i(s_i^*)$ is then a limit of best responses along the trajectory and hence a best response to $x_{-i}^*$.

The condition in \cref{thm:inv} on the best responses that the players follow matters only when a player has several best responses.
For example, suppose that a player is indifferent among all her actions when $s_i = 0$ but has a unique best response to every $s_i > 0$.
Then at almost every sufficiently large time at which $s_i(t) = 0$, she must move toward the same action $b_i(0)$.
If $I_i$ also contains positive values, continuity makes $b_i(0)$ the limit of her best responses as $s_i$ tends to zero.
Without this requirement, the trajectory can converge to a profile with $x_i^* \ne b_i(s_i^*)$, or fail to converge.
In our applications, the best responses to all values that $s_i$ takes at finite times are unique, so this condition holds automatically.

\paragraph{The Lyapunov function.}
Fix a player with $x_i > 0$, write $p = x_i / S$ for her share, and suppress the index $i$.
In the coordinates $\xi = \log S$ and $\zeta = \log p$, consider her displacement toward her best response, measured in units of the total,
\[
    w(\xi, \zeta) = \frac{b(S (1 - p))}{S} - p .
\]
We claim that $w$ is nonincreasing in each coordinate when the other coordinate is fixed.
Let $s = S (1 - p)$ be the sum of the other players' actions.
For fixed $S$, we can write $w = (s + b(s)) / S - 1$.
Increasing $p$ decreases $s$, so the first condition in \eqref{eq:slopes} implies that $w$ does not increase.
For fixed $p < 1$, we can write $w = (1 - p) b(s) / s - p$.
Increasing $S$ increases $s$, so the second condition in \eqref{eq:slopes} implies that $w$ does not increase.
Below we evaluate $w$ along lines on which $p$ can exceed one.
We therefore extend $b$ to all real numbers, setting it equal to $b(\min I_i)$ to the left of $I_i$ and to $b(\max I_i)$ to the right.
For positive arguments the extended function still satisfies both conditions in \eqref{eq:slopes}, and for $p \ge 1$ its value is constant, so both monotonicity properties of $w$ continue to hold.

\begin{figure}[tb]
\centering
\begin{tikzpicture}[x=1.04cm,y=0.84cm,>=Stealth,font=\small]
\draw[->] (0,0)--(5.1,0) node[below] {$\log S$};
\draw[->] (0,0)--(0,4.2) node[above] {$\log p_i$};
\draw[sea,very thick] (.38,3.8) .. controls (1.42,2.77) and (2.43,2.54) .. (2.8,2.4) .. controls (3.4,2.17) and (3.74,1.3) .. (4.72,.94);
\draw[navy,thick,->] (.52,.12)--(4.23,3.83);
\draw[densely dashed,gray] (1.19,.79)--(2.8,.79)--(2.8,2.4);
\fill[navy] (1.19,.79) circle (2pt) node[left] {$A$};
\fill[sea] (2.8,2.4) circle (2pt) node[above left] {$B$};
\node[navy,anchor=west] at (3.97,3.12) {$q_i$ fixed};
\node[sea] at (4.2,.46) {$w=0$};
\begin{scope}[xshift=7cm]
\draw[->] (0,1.1)--(5.2,1.1) node[right] {$h$};
\draw[->] (.55,.22)--(.55,4.2) node[above] {$w_h$};
\fill[sea!13] (.55,1.1)--(.55,3.44) .. controls (1.55,3.0) and (2.45,1.6) .. (3.37,1.1)--cycle;
\draw[navy,very thick] (.55,3.44) .. controls (1.55,3.0) and (2.45,1.6) .. (3.37,1.1) .. controls (4,.77) and (4.32,.66) .. (4.96,.28);
\fill[navy] (.55,3.44) circle(2pt) node[left] {$A$};
\fill[sea] (3.37,1.1) circle(2pt) node[above right] {$B$};
\node[sea] at (1.43,1.78) {$E_i$};
\node[below left] at (.55,1.1) {$0$};
\end{scope}
\end{tikzpicture}
\caption{Measuring a player's incentive to increase her action.
In the left panel, moving northeast from the current point $A$ along a line of slope one keeps $q_i = x_i / S^2$ fixed, and the displacement $w$ is zero at $B$.
In the right panel, $E_i$ is the area under the graph of $w_h$ between $A$ and $B$.
If the player wants to decrease her action, we integrate in the opposite direction.}\label{fig:inv}
\end{figure}
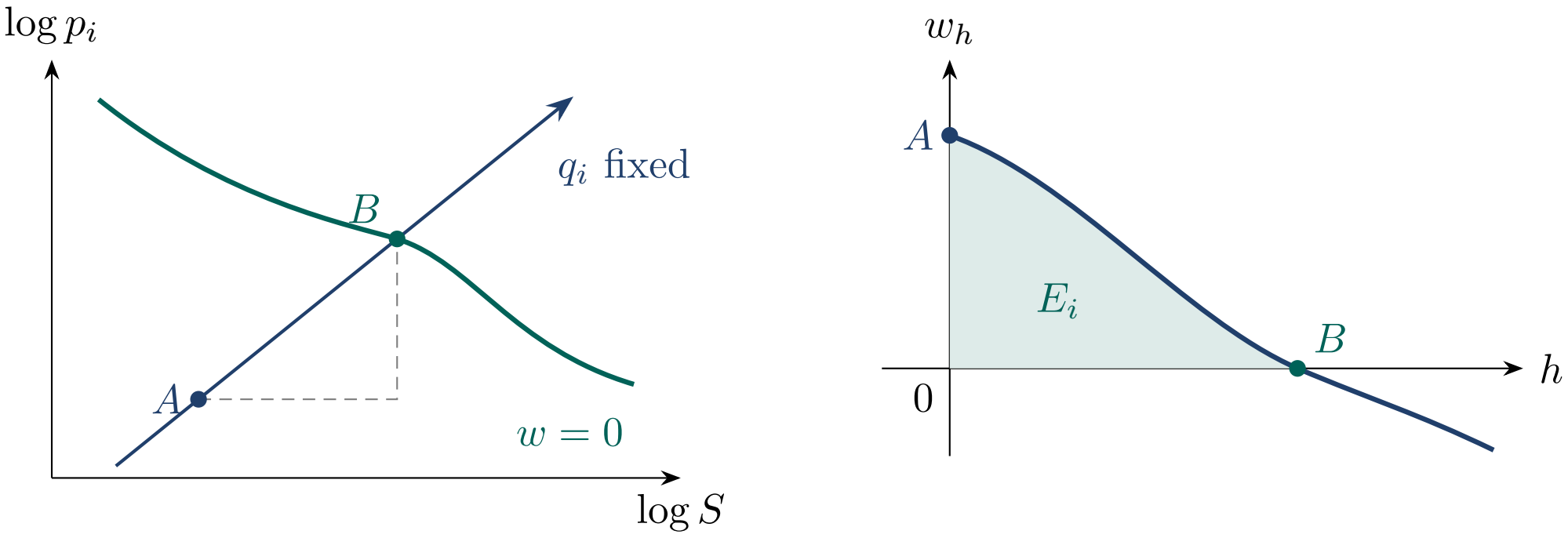

Consider the vector $z = (\sqrt{x_1}, \ldots, \sqrt{x_n})$.
Inversion in the unit sphere maps $z$ to $z / \|z\|^2$, and the square of the $i$th coordinate of the image is $q_i = x_i / S^2 = p_i / S$.
Holding $q_i$ fixed amounts to moving along a line of slope one in the coordinates $(\xi, \zeta)$, as in \cref{fig:inv}.
With $[d]_+ = \max\{d, 0\}$, let
\begin{equation}\label{eq:energy}
    w_h = w(\xi + h, \zeta + h),\qquad
    E_i = \int_0^\infty [w_h]_+ \dd h + \int_{-\infty}^0 [-w_h]_+ \dd h,
    \qquad \Phi = \sum_i a_i E_i .
\end{equation}
Since $w_h$ is nonincreasing in $h$, the first integral is positive only if the player wants to increase her action, i.e., if $w_0 > 0$.
Similarly, the second integral is positive only if $w_0 < 0$.
The nonzero integral runs from the current point to the point where the line meets the curve $w = 0$, as in \cref{fig:inv}, or along the whole ray if the line does not meet this curve.
Where $b$ is the best response, the points of this curve are those at which the player's share is optimal given the total.
When $s + b(s)$ is strictly increasing, they form the graph of the share function of Cornes and Hartley in the coordinates $(\xi, \zeta)$.
If $x_i = 0$, then $p = 0$, and we take $w_h = b(S e^h) / (S e^h)$, which is the limit of $w_h$ as $p \to 0$.
At a profile with $s_i \in I_i$ for every $i$, the function $\Phi$ is zero if and only if $x_i = b_i(s_i)$ for every $i$.

\paragraph{Why it decreases.}
The line of slope one has the following advantage.
Moving both coordinates by $k$ changes $E_i$ by exactly $-\int_0^k w_h \dd h$.
If only one coordinate moves, the monotonicity of $w$ shows that the change in each of the two integrals in equation~\eqref{eq:energy} lies between zero and the change caused by moving both coordinates by the same amount.
Moreover, at most one of the two integrals has a nonzero first-order change.
Write $d_i = \dot x_i$ for the velocity of player $i$ and $Z = \dot S = \sum_i d_i$.
Over a short time interval, we first shift both coordinates by the change in $\xi$ and then shift $\zeta$ by the remaining change.
Let $t_0$ be a time after which $S$ is bounded away from zero, $s_i(t) \in I_i$ for every $i$, and each player $i$ follows the best response $b_i(s_i(t))$ at almost every time.
For almost every $t > t_0$ with $x_i(t) > 0$, equation~\eqref{eq:br} gives $a_i w_0 = d_i / S$.
Applying the bounds on the two shifts yields
\[
    a_i \dot E_i = -\frac{d_i}{S} \big[(1 - \beta_i) \dot \xi + \beta_i \dot \zeta_i\big],
    \qquad \dot \xi = \frac{Z}{S},\quad \dot \zeta_i = \frac{d_i - p_i Z}{S p_i}
\]
for some $\beta_i \in [0, 1]$.
The share of player $i$ changes at the rate $\dot p_i = (d_i - p_i Z) / S$.
Completing the square, we can therefore write
\begin{equation}\label{eq:square:one}
    a_i \dot E_i = -\frac{1}{S^2} \Big[\frac{\beta_i}{p_i} (d_i - p_i Z)^2 + (1 - \beta_i) p_i Z^2\Big]
    - \frac{\dot S}{S} \dot p_i .
\end{equation}
The last term can be positive, but the shares always sum to one, so these terms cancel when we sum over the players.
Player $i$ contributes nothing at almost every time at which $x_i = 0$.
Thus
\begin{equation}\label{eq:squares}
    -S^2 \dot \Phi =
    \sum_{i : p_i > 0} \frac{\beta_i}{p_i} (d_i - p_i Z)^2
    + \sum_i (1 - \beta_i) p_i Z^2 ,
\end{equation}
and $\Phi$ is nonincreasing along the trajectory after time $t_0$.
The first sum measures changes in the shares and the second measures changes in the total.

Since the coefficients $\beta_i$ can vanish, $\dot \Phi = 0$ does not by itself imply that the players are at rest.
To show that every limit point is a fixed point of the dynamics, i.e., a profile $x$ with $x_i = b_i(s_i)$ for every $i$, consider a complete trajectory in the limit set.
Along this trajectory $\Phi$ is constant.
Consider a maximal open interval of time on which $\dot S \ne 0$.
At almost every time in this interval, the second sum in equation~\eqref{eq:squares} forces $\beta_i = 1$ for every $i$ with $p_i > 0$.
The first sum then implies that every share is constant on the interval.
At fixed shares, the rate of change $\dot \xi = \sum_i a_i w_i$ of $\log S$ is a nonincreasing function of $S$, by the monotonicity of each $w_i$ in $\xi$.
Going backward in time, $|\dot \xi|$ therefore cannot decrease.
At a finite left endpoint we would have $\dot S = 0$, and if the interval extended to $-\infty$, we would violate the bounds on $S$.
A similar argument applies when the total is fixed.
Finally, \cref{app:thm:inv:proof} shows that the original trajectory cannot drift along a continuum of fixed points, so it converges to a single fixed point.

\subsection{Bounds on the Slopes of the Best Responses}\label{sec:inv:additive}

In \cref{thm:inv} the upper bound on the increase in a best response is proportional to the best response itself.
We now give an alternative with an absolute bound on the slope.
This result also applies when the players can take both positive and negative actions.

\begin{theorem}\label{thm:additive}
Let $n \ge 3$ and $K_i \ge 0$.
Each player chooses an action from a compact interval and has a unique best response $b_i(s)$ to the sum $s$ of the other players' actions.
Suppose that all secant slopes of $b_i$ are in $[-1, K_i]$.
The following condition is necessary and sufficient for every trajectory of every such game to converge to a Nash equilibrium for all positive speeds.
\begin{equation}\label{eq:additive:cap}
    \max_j \sum_{i \ne j} \frac{K_i}{1 + K_i} \le 1 .
\end{equation}
If the condition fails, there is such a game with smooth utilities, a unique Nash equilibrium, and a nonconstant periodic trajectory for a choice of two distinct speeds.
\end{theorem}

If all players have the same bound $K$, the condition is $K \le 1 / (n - 2)$.
When the speeds are equal, \cref{thm:aggregate} allows all slopes up to any bound smaller than $2 / (n - 2)$.
Thus, allowing different speeds halves the range of positive slopes for which convergence is guaranteed.
In the example of contributions to one project that follows \cref{thm:aggregate}, $K_i / (1 + K_i)$ corresponds to an upper bound on the positive part of the ratio $V_i'' / C_i''$.

To explain the sum in \eqref{eq:additive:cap}, let $\theta_i = K_i / (1 + K_i)$ and compare two equilibria whose totals differ by $\Delta S > 0$.
Since $s + b_i(s)$ is nondecreasing, the sum of the other players' actions is also larger at the equilibrium with the larger total.
If player $i$'s action differs by $\Delta x_i$ between the two equilibria, then $\Delta x_i \le K_i (\Delta S - \Delta x_i)$, i.e., $\Delta x_i \le \theta_i \Delta S$.
Thus $\theta_i$ bounds the fraction of the increase in the total that player $i$ can account for.

There is a similar interpretation along the dynamics.
In the integral of \cref{sec:inv:slopes}, we kept $x_i / S^2$ fixed as we varied $S$, so in the $(S, x_i)$ plane we integrated along curves of slope $2 x_i / S$.
Here we integrate along straight lines of slope $2 \theta_i$.
The same completion of squares works if $\sum_i \theta_i \le 1$.

Condition~\eqref{eq:additive:cap} only requires that this inequality hold after we omit any one player.
To see why this suffices, consider two times at which the total $S$ is the same, once while it is rising and once while it is falling.
At least one player's action is no smaller at the first of these times than at the second.
For this player, $b_i(S - x_i) - x_i$ is no larger at the first time, since $s + b_i(s)$ is nondecreasing.
Hence she does not increase the difference between the two velocities of the total, and we can bound this difference using only the players whose actions are smaller while the total is rising.
Only these players enter the sum in \eqref{eq:additive:cap}.

The main difficulty is that the trajectory may cross the same level of $S$ many times.
In \cref{app:additive} we match the upward and downward crossings such that we can integrate this comparison over time even though the number of crossings changes.

\subsection{Tullock Contests and the Kelly Mechanism}\label{sec:inv:contest}

In a Tullock contest~\cite{tullock1980efficient}, $n$ players compete for a prize.
Player $i$ exerts effort $y_i \ge 0$ at a cost of $c_i(y_i)$, and the prize is worth $v_i > 0$ to her.
In the simplest version, the probability of winning is proportional to the effort exerted.
For example, one can think of the players as buying lottery tickets, with one ticket drawn uniformly at random to determine the winner.
If the other players exert a total effort of $s_i > 0$, player $i$ solves
\[
    \max_{y_i \ge 0} \left( v_i \frac{y_i}{y_i + s_i} - c_i(y_i) \right).
\]
Since the winning probability is strictly concave in $y_i$, so is the utility whenever $c_i$ is convex.

More generally, let $x_i = f_i(y_i)$ be the \emph{impact} of player $i$'s effort, where $f_i$ is strictly increasing and concave with $f_i(0) = 0$.
Let $S = \sum_j x_j$ be the total impact.
Player $i$ wins with probability $p_i = x_i / S$ when $S > 0$.
A common choice is $f_i(y_i) = y_i^{r_i}$, where $0 < r_i \le 1$ allows for diminishing returns to effort.
A \emph{saturating impact function} has a finite upper bound, as when a firm's investment can bring its production close to a capacity limit.
Two examples are $f_i(y) = 1 - e^{-y}$ and $f_i(y) = y / (1 + y)$.

We can also interpret $p_i$ as a share of a divisible resource.
In the \emph{Kelly mechanism}~\cite{kelly1997charging,johari2004efficiency}, users share a communication link of unit capacity.
A user who bids $y_i$ pays $y_i$ and receives a fraction $p_i = y_i / \sum_j y_j$ of the capacity.
The value $V_i(p_i)$ of this fraction can be a nonlinear, increasing concave function.
For example, a user may value the first half of the link's capacity more than the second half.

We study both models by considering the utility function
\begin{equation}\label{eq:contest}
    u_i(y) = V_i(p_i) - c_i(y_i),
    \qquad
    p_i = \frac{f_i(y_i)}{\sum_j f_j(y_j)}.
\end{equation}
Tullock contests correspond to $V_i(p) = v_i p$, and the Kelly mechanism corresponds to $f_i(y) = c_i(y) = y$.
We assume that $f_i$ is continuous, strictly increasing, and concave on $[0, \infty)$, that $V_i$ is continuous, strictly increasing, and concave on $[0, 1]$, and that $c_i$ is continuous, strictly increasing, and convex, with $f_i(0) = c_i(0) = 0$.
When the total impact is zero, we give each player a share of $1 / n$.
We also assume that at least two players initially exert positive effort.
By \eqref{eq:average}, these efforts stay positive, so the opponents of every player have positive total impact at all finite times.

The players adjust their efforts $y_i$, not their impacts $x_i$.
Let $b_i(s)$ be the impact of player $i$'s best response when the total impact of the other players is $s > 0$.
Then the dynamics are
\begin{equation}\label{eq:effort}
    \dot y_i = a_i \big(f_i^{-1}(b_i(s_i)) - y_i\big),\qquad x_i = f_i(y_i).
\end{equation}
The distinction between effort and impact matters even though we can solve a player's optimization problem in either variable.
For instance, suppose $f_i(y_i) = \sqrt{y_i}$, the current effort is $1$, and the optimal effort is $9$.
The corresponding impacts are $1$ and $3$.
Moving halfway toward the optimal effort gives effort $5$ and impact $\sqrt{5}$.
Moving halfway toward the optimal impact gives impact $2$ and effort $4$.

\begin{theorem}\label{thm:contest}
In either of the following cases, for all positive speeds every trajectory of equation~\eqref{eq:effort} converges to a Nash equilibrium.
\begin{enumerate}[label=(\roman*)]
\item There are two players.
\item For every player, $f_i(y) = k_i y^{r_i}$ for some $k_i > 0$ and $0 < r_i \le 1$.
\end{enumerate}
If every $V_i$ is differentiable on $(0, 1)$, the Nash equilibrium is unique.
\end{theorem}

This includes Tullock contests in which the players have different values for the prize and different returns to effort, as well as the Kelly mechanism for a single resource with different concave valuations.
With $f_i(y) = y$ and linear prize values $V_i(p) = v_i p$, case (ii) answers the question of Elkind, Ghosh, and Goldberg~\cite{elkind2024continuous}, who proved convergence when the speeds are equal.
Some players may exert zero effort in the limit.
In both cases of the theorem, the distance to the equilibrium and the Nash gap decay exponentially if $V_i$, $f_i$, and $c_i$ are smooth near the equilibrium and every player with zero equilibrium effort has a strictly negative marginal utility of effort at the equilibrium.
\Cref{prop:kellyrate} gives sharp exponents for both.

In case (i) we set each best response to zero against zero effort of the opponent.
This gives a continuous extension, so the planar argument of \cref{thm:plane} applies to the efforts.
We show in \cref{app:thm:contest:proof} that the efforts stay bounded and bounded away from zero.
Thus the limit is a Nash equilibrium of the original contest.

To prove case (ii), we first show that the impact $b_i(s)$ of the best response satisfies the two conditions in \eqref{eq:slopes}.
We then account for the fact that the players adjust their efforts and not their impacts.

\paragraph{The impact of a best response.}
In terms of the impact $x$, player $i$ maximizes $V_i(x / (x + s)) - C_i(x)$, where $C_i = c_i \circ f_i^{-1}$ is the cost of impact $x$.
Since $f_i^{-1}$ is convex and $c_i$ is convex and increasing, $C_i$ is convex.
Fix the player and suppress the index $i$.
We sketch the argument for differentiable functions and positive best responses.
\Cref{app:thm:contest:proof} handles kinks and zero best responses with subgradients and supergradients.

First, we show that the optimal share $b(s) / (s + b(s))$ is nonincreasing in $s$, which is equivalent to the second condition.
Suppose that $s$ increases and the optimal share strictly increases.
Then the optimal impact increases, so the marginal cost of impact does not decrease.
On the other hand, the marginal value of the share does not increase, and the derivative $s / (s + b)^2 = (1 - p) / (s + b)$ of the share with respect to impact strictly decreases.
This contradicts the first-order condition, which equates the product of these two quantities with the marginal cost of impact.

Second, we show that $b$ decreases by at most half the increase in $s$, which implies the first condition.
Let $0 < s_1 < s_2$ and $b_k = b(s_k)$ for $k = 1, 2$, and suppose that $b_2 < b_1$.
Then the marginal cost of impact at $b_2$ is at most that at $b_1$.
The share at $b_2$ against $s_2$ is smaller than the share at $b_1$ against $s_1$, so the marginal value of the share at $b_2$ is at least as large.
By the first-order conditions, the derivatives of the share with respect to impact must therefore satisfy
\[
    \frac{s_2}{(s_2 + b_2)^2} \le \frac{s_1}{(s_1 + b_1)^2} .
\]
Taking square roots and rearranging gives
\[
    b_1 - b_2 \le \Big(\sqrt{s_1 / s_2} - 1\Big) b_2 + \sqrt{s_1 s_2} - s_1 \le \frac{s_2 - s_1}{2},
\]
where the last step uses $\sqrt{s_1 s_2} \le (s_1 + s_2) / 2$.

\paragraph{Adjusting efforts instead of impacts.}
Let $\gamma = 1 / r_i$.
For $f_i(y) = k_i y^{r_i}$, equation~\eqref{eq:effort} shows that the rate of change of the impact at a positive action, divided by $a_i S$, is
\begin{equation}\label{eq:wp}
    w(\xi, \zeta) = \frac{p}{\gamma} \left[\left(\frac{b(S (1 - p))}{S p}\right)^\gamma - 1\right] .
\end{equation}
We use this function in place of the displacement $w$ of \cref{sec:inv:slopes}.
At a fixed share, the function \eqref{eq:wp} is nonincreasing in $S$ by the second condition in \eqref{eq:slopes}.
At a fixed total, let $z = b(s) / (S p)$, where $s = S (1 - p)$.
At almost every $s$,
\[
    -\frac{\gamma}{p} \frac{\partial w}{\partial \zeta} = 1 + (\gamma - 1) z^\gamma + \gamma z^{\gamma - 1} b'(s) > 0,
\]
since $1 + (\gamma - 1) z^\gamma \ge \gamma z^{\gamma - 1}$ by the inequality of arithmetic and geometric means and $b'(s) \ge -1/2$ by the bound above.
For $\gamma = 1$ the expression equals $1 + b'(s)$, also when $b(s) = 0$.
Thus $w$ is again nonincreasing in each coordinate, and using it in equation~\eqref{eq:energy} gives exactly equation~\eqref{eq:squares}.
The proof in \cref{app:thm:contest:proof} also handles players whose effort is initially zero, for whom the impact function $k_i y^{r_i}$ with $r_i < 1$ has infinite slope at zero.

\paragraph{Logarithmic and saturating impact functions.}
For any number of players, we now allow impact functions that are not power functions, such as logarithmic and saturating ones.
For the players with such impact functions, we assume a condition on the impact function and a bound on the curvature of the value function.

\begin{theorem}\label{thm:impact}
Consider the game in equation~\eqref{eq:contest} under the assumptions at the start of this subsection, and suppose that every $V_i$ is differentiable on $(0, 1)$.
Assume that every player whose impact function is not a power function $k_i y^{r_i}$ as in \cref{thm:contest} satisfies the following two conditions.
\begin{enumerate}[label=(\roman*), nosep]
\item The impact function $f_i$ is twice continuously differentiable with $f_i' > 0$ on $(0, \infty)$, and both $y \mapsto \log f_i'(y)$ and $z \mapsto 1 / f_i(e^z)$ are convex.
\item The value function $V_i$ is twice continuously differentiable on $(0, 1)$ and satisfies
\[
    0 \le -\frac{p V_i''(p)}{V_i'(p)} \le 1 \qquad (0 < p < 1).
\]
\end{enumerate}
Then for all positive speeds, every trajectory of equation~\eqref{eq:effort} converges to the unique Nash equilibrium.
\end{theorem}

For $0 < r \le 1$, the impact functions
\[
    \log(1 + y^r),\qquad 1 - e^{-y^r},\qquad \frac{y^r}{1 + y^r}
\]
satisfy condition (i), and rescaling the effort or the impact by a positive factor preserves it.
The convexity of $1 / f_i(e^z)$ in (i) holds whenever the elasticity $y f_i'(y) / f_i(y)$ of impact with respect to effort is nonincreasing.
Condition (ii) says that $p V_i'(p)$ is nondecreasing, i.e., the marginal value of the share falls at most in inverse proportion to the share.
It holds for $V_i(p) = v_i p^{\nu_i}$ with $0 < \nu_i \le 1$ and for $V_i(p) = v_i \log(1 + \lambda_i p)$ with $\lambda_i > 0$.
Different players can have different impact functions and value functions.

Condition (ii) cannot be dropped.
Suppose that a player's effort counts in several independent draws, each for one prize, and that she can use only a limited number of the prizes that she wins.
Her expected value is then a concave function of her winning probability, but it can violate condition (ii).
In \cref{sec:failure:effort}, we construct such contests with three players, both for the impact function $1 - e^{-y}$ and for $y / (1 + y)$.
Their dynamics converge when the speeds are equal, but there is an attracting periodic orbit for some other speeds (\cref{thm:lottery}).

Under the same assumptions near the equilibrium as for \cref{thm:contest}, both the distance to the equilibrium and the Nash gap decay exponentially (\cref{prop:kellyrate}).
If every player, including those with power impact functions, satisfies (ii), the exponents for the distance are at least $2 \amin / 3$ for two players and $\amin / 2$ for more players.

The proof of \cref{thm:contest} does not extend directly.
For power impact functions, it replaces the displacement $w$ by the rate of change of the impact divided by $a_i S$, given by equation~\eqref{eq:wp}.
It needs this ratio to be nonincreasing in the player's share when the total impact is fixed, which can fail for other impact functions.
For example, let $f_i(y) = 1 - e^{-y}$, so that a player with impact $x_i$ exerts effort $-\log(1 - x_i)$.
If her best response is zero, which happens for large $s_i$ when the prize value and the cost are linear, the ratio equals $(1 - x_i) \log(1 - x_i) / S$.
For a fixed total $S$, it increases with her share $x_i / S$ when $x_i > 1 - e^{-1}$.

However, we can choose the term $E_i$ of each player separately.
By \eqref{eq:square:one}, the terms for power impact functions satisfy
\begin{equation}\label{eq:term:bound}
    a_i \dot E_i \le -\frac{\dot S}{S} \dot p_i .
\end{equation}
Since the shares sum to one, the right sides sum to zero.
Hence $\sum_i a_i E_i$ is nonincreasing for any nonnegative functions $E_i$ that satisfy \eqref{eq:term:bound}.
We construct such a function for a player whose impact function is not a power function.

Fix her current impact $x_i > 0$, and let $B_i(u)$ be her optimal effort when the other players' total impact is $u$.
Suppose first that her current effort is at most $\max_u B_i(u)$.
Then we can vary $u$, starting from the other players' current total impact $s_i$, until her current effort becomes optimal, i.e., until $B_i(u) = f_i^{-1}(x_i)$.
There can be such a value of $u$ on either side of $s_i$.
From $u = s_i$ to the nearest such value on either side, we integrate the absolute difference $|B_i(u) - f_i^{-1}(x_i)|$ against the absolute change in her share,
\[
    \left|\dd\left(\frac{x_i}{x_i + u}\right)\right|
    = \frac{x_i\, |\dd u|}{(x_i + u)^2}.
\]
If there are such values on both sides, we take the smaller of the two integrals.
Dividing the integral by $x_i (f_i^{-1})'(x_i)$ gives $E_i$.

After this normalization, the integrand is the absolute value of the rate at which her impact would change if the other players' total impact were $u$, divided by $a_i$ times the total impact $x_i + u$, and the variable of integration is the logarithm of this total impact.
Thus the new term is comparable with the terms for power impact functions.
Only the path is different, since her impact, rather than $p_i / S$, stays fixed along it.

\Cref{app:thm:impact:proof} proves \eqref{eq:term:bound} for the new terms.
For a player who increases her effort, we bound the change of the integrand at each point.
For a player who decreases her effort, such bounds can fail, and we instead bound the change of the whole integral by comparing the ranges of $u$ over which her optimal effort falls below each given level.
A player whose effort exceeds $\max_u B_i(u)$ needs a separate argument.
She decreases her effort, and we omit her term as long as this is the case.
The remaining upper bounds then sum to at most a constant times the magnitude of the change in her impact per unit time.
This error is integrable, since her impact decreases throughout this time.

\paragraph{General impact functions when the speeds are equal.}
For a general concave impact function $f_i$, the players still adjust their efforts.
By concavity of $f_i$, if the player's speed is one, the rate of change of the impact is at least the displacement $b_i - x_i$.
In other words, the impact increases at least as fast as it would if the player adjusted her impact directly toward $b_i$ at speed one, and it decreases at most as fast.
We need this extra rate of change to enter our estimates with the right sign.

When the speeds are equal, we achieve this by modifying the Nash gap.
We divide the marginal gain from increasing the impact by the marginal value of the share at each point along the deviation.
This gives player $i$'s contribution to a Nash gap measured in units of share,
\begin{equation}\label{eq:units}
    \mathcal E_i = \int_{x_i}^{b_i(s_i)}
    \left[\frac{s_i}{(s_i + t)^2} - \frac{C_i'(t)}{V_i'(t / (s_i + t))}\right] \dd t ,
\end{equation}
where $C_i'$ is the derivative of the convex function $C_i$, which exists almost everywhere.
The integrand is nonnegative below the optimal impact and nonpositive above it, also when the optimal impact is zero.
With a linear prize value $V_i(p) = v_i p$, $\mathcal E_i$ is player $i$'s gain from deviating divided by $v_i$.

For $b = b_i(s_i)$, the first term in the integrand gives $\int_{x_i}^{b} s_i / (s_i + t)^2 \dd t = b / (s_i + b) - x_i / S$.
In $\mathcal E = \sum_i \mathcal E_i$ the terms $-x_i / S$ sum to $-1$, so their derivatives cancel.
In \cref{app:thm:units:proof} we use convexity of the cost in effort to bound the rate of change of each player's cost separately.
In the remaining terms of $-\dot{\mathcal E}$, the coefficient of each $\dot x_i$ is nonnegative.
With the common speed normalized to one, we can therefore replace $\dot x_i$ by $b_i - x_i$ in these terms to obtain a lower bound.

\begin{theorem}\label{thm:units}
Consider the game in equation~\eqref{eq:contest} under the assumptions at the start of this subsection, with a common speed $a$.
Suppose that each $V_i$ is twice continuously differentiable on $(0, 1)$, and that for some $\kappa \in [0, 1]$ and all $p \in (0, 1)$, the relative curvature $\rho_i(p) = -p V_i''(p) / V_i'(p)$ satisfies
\[
    \rho_i(p) \le 4 \kappa \qquad\text{and}\qquad (1 - p) \rho_i(p) \le \kappa .
\]
Then every trajectory converges to the unique Nash equilibrium.
Both the distance to the equilibrium and the Nash gap decay exponentially.
For $\kappa < 1$ their respective exponents are at least $(1 - \kappa) a / 2$ and $(1 - \kappa) a$.
For all $t \ge 0$ the Nash gap in units of share satisfies
\[
    \mathcal E(t) \le e^{-(1 - \kappa) a t} \mathcal E(0).
\]
\end{theorem}

For a linear prize value we can take $\kappa = 0$, so with equal speeds the dynamics converge for arbitrary concave impact functions.
Whether this guarantee extends to arbitrary speeds is open.
If both the impact functions and the value functions $V_i$ are arbitrary concave functions, convergence can fail with three players, even when the speeds are equal (\cref{thm:cycle:contest}).

For $V_i(p) = v_i p^{\nu_i}$ with $0 < \nu_i \le 1$, we can take $\kappa = 1 - \min_i \nu_i$, so the bound with prefactor $\mathcal E(0)$ has exponent $a \min_i \nu_i$.
When some $\nu_i < 1$, we obtain a larger asymptotic exponent for these value functions.
Near equilibrium the Nash gap is comparable to $\mathcal E$, and $\|\dot y\|_2 = O(\sqrt{\mathcal E})$.
By estimating $\dot{\mathcal E}$ more closely there, we show that $\mathcal E(t) = O(e^{-a t})$, with a constant that can depend on the game and the trajectory.
Hence the Nash gap is $O(e^{-a t})$ and the distance to the equilibrium is $O(e^{-a t / 2})$.
At $\kappa = 1$ the displayed bound only gives that $\mathcal E$ does not increase.
In \cref{app:thm:units:proof} we use an additional term in the derivative of $\mathcal E$ to obtain a positive exponent that can depend on the game.

\paragraph{Tullock contests with risk-averse players.}
In a contest for money, a player's attitude to risk can depend on how much she has spent.
Suppose that player $i$'s effort is at most $\bar y_i > 0$, that her impact function is a power function as in \cref{thm:contest}, and that her cost function $c_i$ is twice continuously differentiable.
Let $\omega_i$ be her initial wealth, so that her wealth after paying the cost is $z_i = \omega_i - c_i(y_i)$.
If she receives a prize $R_i$ when she wins, her expected utility is
\[
    (1 - p_i) U_i(z_i) + p_i\, \mathbb E\, U_i(z_i + R_i) .
\]
Here $R_i$ is a bounded, nonnegative random variable that is independent of the efforts and positive with positive probability.
The cost reduces both the utility of winning and the utility of losing.
Yamazaki~\cite{yamazaki2009production} states an existence and uniqueness result for rent-seeking contests with a fixed monetary prize and players whose absolute risk aversion is nonincreasing in wealth.
Jindapon and Whaley~\cite[Appendix~2]{jindapon2015risk} point out a gap in its proof.
Dickson, MacKenzie, and Sekeris~\cite{dickson2018rent} study share contests, in which the prize is divided in proportion to the players' efforts, with general preferences over the share and the effort.
These papers study equilibria, not dynamics.

\begin{corollary}\label[corollary]{cor:risk}
Suppose that each $U_i$ is twice continuously differentiable with $U_i' > 0$, and that its absolute risk aversion $-U_i'' / U_i'$ is nonnegative and nonincreasing on the interval $[\omega_i - c_i(\bar y_i), \omega_i + \bar R_i]$, where $\bar R_i$ is an upper bound on $R_i$.
Then for all positive speeds, every trajectory of equation~\eqref{eq:effort} converges to the unique Nash equilibrium.
\end{corollary}

In \cref{app:cor:risk:proof} we show that the expected utility is strictly concave in effort whenever the other players have positive total impact.
We verify both conditions in \eqref{eq:slopes} for the impact of the best response and prove existence and uniqueness of the Nash equilibrium without relying on the result of Yamazaki.

\paragraph{An efficient auction.}
Yang and Hajek~\cite{yang2006revenue} study the following auction for a divisible good of unit supply.
When the total bid $S = \sum_j y_j$ is positive, a bidder who bids $y_i$ receives the fraction $y_i / S$ of the good and pays $y_i (S - y_i)$~\cite[equations~(12) and (16)--(17)]{yang2006revenue}.
If all bids are zero, we divide the good equally, whereas Yang and Hajek leave it unallocated.
This difference has no effect on \cref{cor:auction}.
At least two bids are initially positive and remain positive at every finite time by \eqref{eq:average}.
We also show in \cref{app:cor:auction:proof} that the total bid stays bounded away from zero.

If the other bids sum to $s > 0$, a bidder obtains the share $p < 1$ by bidding $s p / (1 - p)$, and she then pays $s^2 p / (1 - p)$.
The derivative of this payment with respect to $p$ is $S^2$, so all bidders face the same marginal price $S^2$ for their shares.

Yang and Hajek~\cite[Section~2]{yang2006revenue} assume that the valuations are strictly increasing, strictly concave, and continuously differentiable at positive quantities.
They show that the auction has a Nash equilibrium whose allocation is efficient, i.e., maximizes the sum of the bidders' valuations~\cite[Proposition~3.7]{yang2006revenue}.
By the same result, the auction can also have inefficient equilibria, in which one bidder bids so much that the others prefer not to bid.

Yang and Hajek prove convergence to an efficient equilibrium for different dynamics~\cite[equation~(22) and Proposition~4.1]{yang2006revenue}.
In their dynamics, each bid rises or falls at a rate proportional to the bid, according to whether the bidder's marginal valuation is above or below the marginal price.
They assume smooth, strongly concave valuations and positive initial bids.
We show that continuous best-response dynamics also converge to an efficient equilibrium.

\begin{corollary}\label[corollary]{cor:auction}
Suppose that each bidder $i$ has utility $V_i(y_i / S) - y_i (S - y_i)$, where $V_i$ is continuous, strictly increasing, and concave on $[0, 1]$.
Then for all positive speeds, every trajectory that starts with at least two positive bids converges to a Nash equilibrium.
The limiting shares maximize $\sum_i V_i(p_i)$ over all allocations of the good.
\end{corollary}

Against a total $s$ of the other bids, a bidder's optimal share is nonincreasing in $s$.
For $s > 0$, the square of the resulting total bid is a supergradient of her valuation at the optimal share.
Thus, as $s$ increases, the total bid cannot decrease if the optimal share falls, and it increases if the share stays constant.
These are the two conditions in \eqref{eq:slopes}, so \cref{thm:inv} gives convergence to a single profile, even when several allocations are efficient and there is a continuum of equilibria (\cref{app:cor:auction:proof}).

Let $T$ be the limiting total bid and $p_i$ the limiting share of bidder $i$.
At each finite time, the other bids have a positive sum, so the supergradient inequality holds at each bidder's best response.
Passing to the limit by continuity of the valuation and convergence of the best responses gives $V_i(q) \le V_i(p_i) + T^2 (q - p_i)$ for every bidder $i$ and every $q \in [0, 1]$, also when $p_i$ is zero or one.
Adding these inequalities over the bidders shows that no allocation of the good gives a larger sum of valuations.

\paragraph{Other uses of these arguments.}
We use \cref{thm:inv} and its proof for two more models.
In Cournot competition in one market, a firm's profit need not be concave in its output.
The marginal profit divided by the price is nevertheless decreasing in its output, so the best response is unique, and we show that it satisfies both conditions in \eqref{eq:slopes} (\cref{thm:cournot}).
In Lottery Blotto with two battlefields, the two conditions need not hold, and we vary the slope of the path along which we integrate (\cref{thm:equal}).

\section{Comparing Best Responses with Future Actions}\label{sec:future}

Suppose that a user of a road network changes her route today and changes it again tomorrow.
Her choice tomorrow may be better for tomorrow's traffic, but it cannot improve on her best response to today's traffic.
This gives one inequality for each user and each pair of times.
We combine these inequalities over all users, even if they adjust at very different speeds.

We first explain the comparison with future actions for general concave games.
We then study congestion games.
If all users experience the same delays and adjust at the same speed, a modification of the Nash gap gives a sharp bound on the degree of the delays.
If they adjust at different speeds, we compare their best responses with their future actions.
At the end of the section we allow the delays to depend on the user.
For affine delays, the results on monotone games in \cref{sec:gap:monotone} then lead to a sharp condition for all positive speeds.

\subsection{The Comparison with Future Actions}\label{sec:future:comparison}

Consider a trajectory of a game in which each player minimizes a cost that is convex and differentiable in her own action.
Let $\tau_i = 1 / a_i$, so that $b_i(t) = x_i(t) + \tau_i \dot x_i(t)$ at every time $t$ at which equation~\eqref{eq:br} holds.
Fix such a time $t$ and some $h > 0$.
We compare player $i$'s current velocity with her average velocity over the next $h$ units of time.
If she kept her current velocity, she would reach $x_i(t) + h \dot x_i(t)$ at time $t + h$.
Her actual action $x_i(t + h)$ can differ because her best response changes and because she slows down as she approaches a fixed best response.

To compare the two, we use that no feasible action costs less than $b_i(t)$ when the other players choose $x_{-i}(t)$.
Consider the action
\[
    y_i(t, h) = x_i(t) + \frac{\tau_i}{h} \big(x_i(t + h) - x_i(t)\big).
\]
If player $i$ moved toward this action at time $t$, her velocity would equal her average velocity on $[t, t + h]$.
For $h < \tau_i$, the action $y_i(t, h)$ lies beyond $x_i(t + h)$ on the line from $x_i(t)$, so it is not obvious that it is feasible.

\begin{lemma}\label[lemma]{lem:future}
Consider a trajectory of a game in which each player minimizes a cost that is convex and differentiable in her own action.
Let $t$ be a time at which equation~\eqref{eq:br} holds, and let $m_i(t)$ be the gradient of player $i$'s cost in her own action at $(b_i(t), x_{-i}(t))$.
Then for every $h > 0$, the action $y_i(t, h)$ is feasible for every player $i$, and
\begin{equation}\label{eq:future:sign}
    \sum_i m_i(t)^\top \big(x_i(t) - x_i(t + h) + h \dot x_i(t)\big) \le 0 .
\end{equation}
\end{lemma}

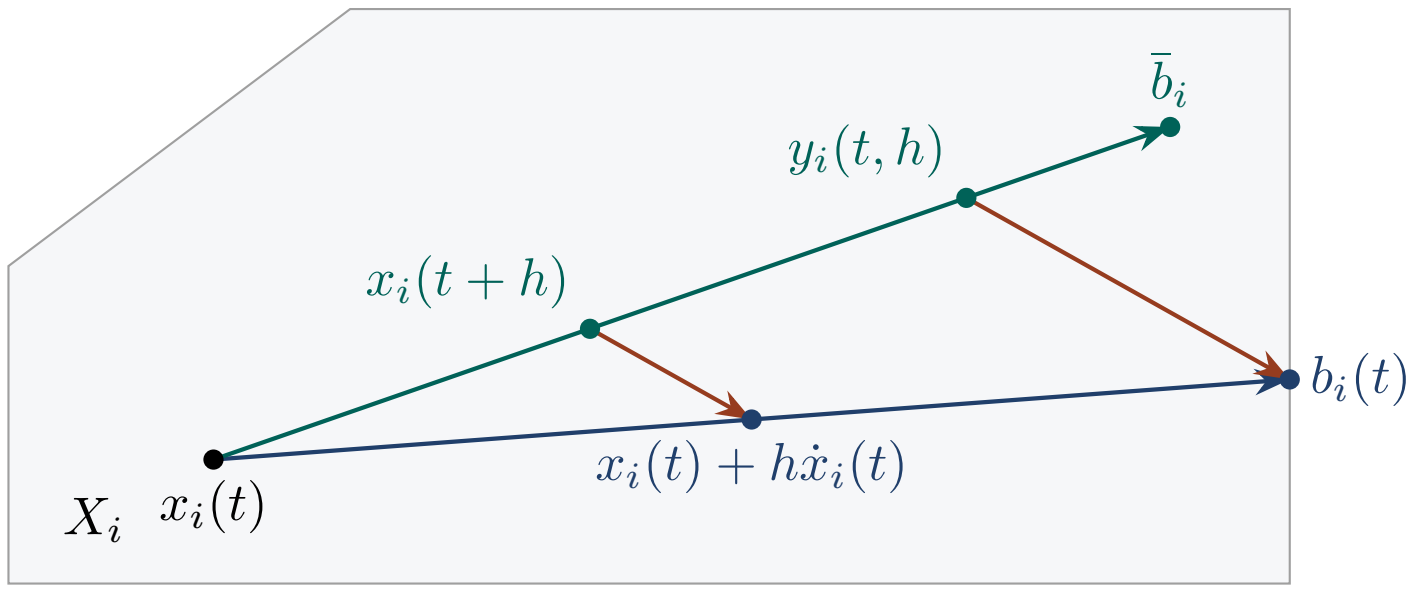
\begin{figure}[htbp]
\centering
\begin{tikzpicture}[x=1.13cm,y=1cm,>=Stealth,font=\small]
\draw[draw=gray!75,fill=navy!4] (0,0) -- (7.5,0) -- (7.5,3.8) -- (2,3.8) -- (0,2.1) -- cycle;
\node at (.5,.42) {$X_i$};
\coordinate (x) at (1.2,.82);
\coordinate (b) at (7.5,1.35);
\coordinate (y) at (5.607,2.551);
\coordinate (f) at (3.404,1.685);
\coordinate (v) at (4.35,1.085);
\coordinate (avg) at (6.8,3.02);
\draw[navy,thick,->] (x)--(b);
\draw[sea,thick,->] (x)--(avg);
\draw[rust,thick,->] (y)--(b);
\draw[rust,thick,->] (f)--(v);
\fill (x) circle(1.9pt) node[below] {$x_i(t)$};
\fill[navy] (b) circle(1.9pt) node[right] {$b_i(t)$};
\fill[navy] (v) circle(1.9pt) node[below] {$x_i(t)+h\dot x_i(t)$};
\fill[sea] (f) circle(1.9pt) node[above left] {$x_i(t+h)$};
\fill[sea] (y) circle(1.9pt) node[above left] {$y_i(t,h)$};
\fill[sea] (avg) circle(1.9pt) node[above] {$\bar b_i$};
\end{tikzpicture}
\caption{Comparison over an interval of length $h=\tau_i/2$.
The average best response $\bar b_i$ is feasible by convexity.
The point $y_i(t,h)$ lies between the current action and this average.
The shorter red arrow is $h/\tau_i$ times the longer one.}\label{fig:future}
\end{figure}

\begin{proof}
By \eqref{eq:average},
\[
    x_i(t + h) = e^{-h / \tau_i} x_i(t) + (1 - e^{-h / \tau_i}) \bar b_i ,
\]
where $\bar b_i$ is the average of $b_i(t + s)$ over $0 \le s \le h$ with weights proportional to $e^{s / \tau_i}$.
Thus $y_i(t, h)$ is a convex combination of $x_i(t)$ and $\bar b_i$, with weight $\tau_i (1 - e^{-h / \tau_i}) / h \le 1$ on $\bar b_i$ (\cref{fig:future}).
Both of these actions are feasible, so $y_i(t, h)$ is feasible.
Since $b_i(t)$ minimizes player $i$'s cost when the other players choose $x_{-i}(t)$, we have $m_i(t)^\top (b_i(t) - y_i(t, h)) \le 0$.
Multiplying by $h / \tau_i$ and using
\[
    \frac{h}{\tau_i} \big(b_i(t) - y_i(t, h)\big) = h \dot x_i(t) - x_i(t + h) + x_i(t)
\]
shows that each term of the sum in \eqref{eq:future:sign} is at most zero.
\end{proof}

The time increment $h$ in \eqref{eq:future:sign} is the same for all players, regardless of their speeds.
In a congestion game, we can therefore collect the terms of all users on each resource, although the users adjust at different speeds.

\paragraph{An example with affine delays.}
Consider a network on which every edge $e$ has the delay $\ell(S_e) = S_e$, where $S_e$ is the total load on the edge.
Each user routes a given demand through the network.
If $x_{ie}$ is her load on edge $e$, she minimizes her total delay $\sum_e x_{ie} S_e$.
This is a potential game.
Indeed, her marginal cost $S_e + x_{ie}$ on edge $e$ is the derivative in $x_{ie}$ of the function $\frac12 \sum_e (S_e^2 + \sum_j x_{je}^2)$, so \cref{prop:potential} gives convergence.
We use this game to show how \eqref{eq:future:sign} rules out a nonconstant periodic trajectory.

On one edge, let $x_i$ be user $i$'s load and $S = \sum_i x_i$.
If she alone changes her load to $b_i = x_i + \tau_i \dot x_i$, her marginal cost becomes
\[
    m_i = S - x_i + 2 b_i = S + x_i + 2 \tau_i \dot x_i .
\]
For a Lipschitz continuous periodic function $u$ with scalar values, write $D_h u(t) = u(t) - u(t+h) + h \dot u(t)$, and let $\langle \cdot \rangle$ denote the average over a period.
By periodicity,
\begin{align*}
    \langle u D_h u \rangle
    &= \tfrac12 \big\langle (u(t) - u(t+h))^2 \big\rangle,\\
    \langle \dot u D_h u \rangle
    &= \tfrac12 \int_0^h \big\langle (\dot u(t) - \dot u(t+s))^2 \big\rangle \dd s .
\end{align*}
For the first equality, expand the square and use $\langle u \dot u \rangle = 0$.
For the second, write $D_h u = \int_0^h (\dot u(t) - \dot u(t+s)) \dd s$.
Hence the average contribution of this edge to the left side of \eqref{eq:future:sign} is
\[
    \langle S D_h S \rangle + \sum_i \langle x_i D_h x_i \rangle
    + 2 \sum_i \tau_i \langle \dot x_i D_h x_i \rangle \ge 0 .
\]
By \eqref{eq:future:sign}, the sum of these contributions over all edges is at most zero.
Thus every term vanishes for every $h$, so the load of every user on every edge is constant.

\paragraph{Nonlinear marginal costs.}
For nonlinear delays, the terms need not separate in this way.
We can still choose how much weight to give to the inequalities for different $h$.
A small $h$ compares velocities at nearby times, whereas a larger $h$ also captures the changes of a slowly adjusting player.

Ruling out periodic orbits alone would not prove convergence.
We therefore apply the same inequalities on finite time intervals and bound the terms at the two endpoints independently of the length of the interval.
In some applications it is simpler to average over trajectories in the limit set.
We then show that the limit set contains an equilibrium and use local attraction to conclude convergence.

\subsection{Congestion Games with Common Delays}\label{sec:gap:traffic}

In a congestion game, users share a set of resources.
User $i$ chooses a vector $x_i$ from a nonempty compact convex set of nonnegative load vectors, where $x_{ie}$ is her load on resource $e$.
Let $S_e = \sum_i x_{ie}$ be the total load on this resource.
If the delay of user $i$ on resource $e$ is $\ell_{ie}(S_e)$ per unit of load, she minimizes her total cost
\begin{equation}\label{eq:congestion}
    C_i(x) = \sum_e x_{ie} \ell_{ie}(S_e).
\end{equation}
In the notation of \cref{sec:model:games}, $u_i(x) = -C_i(x)$.
For increasing convex delay functions, $C_i$ is convex in $x_i$ given $x_{-i}$.
For example, on a directed network, a user can split her demand among all paths from her source to her destination.
Her action specifies her total load on each edge, and the feasible set is the convex hull of the vectors obtained by sending all her traffic along one path.

In this subsection, the delay $\ell_e(S_e)$ on resource $e$ is the same for all users, but we allow a fixed toll $t_{ie} \in \R$ per unit of load, which can depend on the user and can be negative.
Thus $\ell_{ie}(S_e) = \ell_e(S_e) + t_{ie}$.

\subsubsection{Equal Speeds}\label{sec:gap:loads}

If all users adjust at the same speed, the largest degree of the delays that guarantees convergence depends on the number of users.

\begin{theorem}\label{thm:loads}
Fix an integer $p \ge 1$, and consider games of this form in which each delay function is a nonconstant polynomial of degree at most $p$ with nonnegative coefficients.
When the speeds are equal, every trajectory of every such game converges to the unique Nash equilibrium if and only if
\begin{equation}\label{eq:degree}
    (n - 1)(p - 3) \le 4 .
\end{equation}
There is an absolute constant $\delta > 0$ such that the same characterization holds for every choice of speeds with $\amax / \amin \le 1 + \delta$.
If $(n - 1)(p - 3) > 4$, then for every choice of positive speeds there is such a game in which each feasible set is a polytope, the Nash equilibrium is unique, and there is an attracting periodic orbit.
\end{theorem}

When the speeds are equal, cubic delays guarantee convergence for any number of users, and quartic delays for at most five users.
For cubic delays we can allow a speed ratio as large as four (\cref{thm:future:loads} below).

For $n \ge 2$ users, Harks~\cite[Theorem~1]{harks2026monotonicity} characterizes the classes of delay functions for which the negative pseudo-gradient is monotone in every such game without tolls.
For increasing convex $C^2$ delays, the sharp condition is that each delay $\ell$ satisfy $s \ell''(s) \le (2 + 4 / (n - 1)) \ell'(s)$ for all $s > 0$.
For every polynomial in \cref{thm:loads}, we have $s \ell''(s) / \ell'(s) \le p - 1$ for $s > 0$, with equality for $\ell(s) = s^p$.
Thus for these polynomials the degree bound in \eqref{eq:degree} coincides with the bound for monotonicity.
Under the monotonicity condition, Harks proves convergence to the set of equilibria for Frank--Wolfe dynamics~\cite[Corollary~1]{harks2026monotonicity}, in which each user moves toward a minimizer of the linear approximation to her cost.

\paragraph{Why the Nash gap can increase.}
In best-response dynamics, each user moves toward a minimizer of her actual cost, and the Nash gap can increase even if the game is monotone.
To see why, normalize the common speed to one and let $G = \sum_i g_i$.
For each user $i$, optimality of her best response gives
\[
    -\langle \nabla_i C_i(b_i, x_{-i}), b_i - x_i \rangle \ge 0 .
\]
As in \eqref{eq:rows}, we subtract these nonnegative terms from $-\dot G$ to obtain a lower bound.
This bound is a sum of separate terms for the resources, so we can consider one resource at a time and suppress its index.
Write $d_i = b_i - x_i$ for user $i$'s displacement toward her best response on this resource, $S = \sum_i x_i$ for the total load, and $Z = \sum_i d_i$ for its rate of change.
The marginal cost in user $i$'s optimality condition is evaluated at the load $S + d_i$ that results if she alone moves to her best response.
The contribution of this resource to the lower bound on $-\dot G$ is (\cref{app:prop:loads:proof})
\[
    \sum_i d_i [\ell(S + d_i) - \ell(S)] + Z^2 \ell'(S)
    + Z \sum_i b_i [\ell'(S + d_i) - \ell'(S)] .
\]
The first two terms are nonnegative.
In the last term, the summand of user $i$ is nonpositive when she moves against the total, i.e., when $d_i$ and $Z$ have opposite signs, and it can be large in absolute value when her optimal load $b_i$ is large.
For four or more users, the displayed expression is nonnegative under \eqref{eq:degree}, so the Nash gap does not increase (\cref{prop:loads}).
For two and three users, however, \cref{app:thm:loads:proof} gives examples with a single resource in which the expression is negative even under \eqref{eq:degree}.
In these examples, the tolls make the marginal costs at the best responses zero, so the lower bound is exact and the Nash gap increases.

For two and three users, we therefore add to a multiple of the Nash gap a correction for each resource.
To obtain this correction, we sum terms of the form $\int_0^{d_i} r P_i(r) \dd r$ over the users, where the coefficients of the polynomial $P_i$ depend on the loads.
When we differentiate this sum along the trajectory, the rates of change of the best responses appear, and we bound them using the optimality conditions at two nearby times.
\Cref{app:thm:loads:proof} gives these polynomials and constructs the examples in which condition~\eqref{eq:degree} fails.
It proves the resulting polynomial inequalities by an exact computation that subdivides the domain into finitely many cones and checks the signs of the coefficients on each cone.

The same degree bound holds for nearly equal speeds, with a tolerance that does not depend on the game.
To show this, we expand the derivative of the Nash gap, with the corrections for two and three users, around zero displacement.
If \eqref{eq:degree} holds with equality, the quadratic term vanishes in some directions.
In these directions, the nonnegativity of the loads restricts the displacements, and this lets us control the cubic terms.

\paragraph{More general delay functions.}
Assume that each $\ell_e$ is strictly increasing and convex, continuously differentiable on $[0, \infty)$, and twice continuously differentiable on $(0, \infty)$ with $\ell_e'(s) > 0$ for $s > 0$.
Let $E$ be the supremum of $s \ell_e''(s) / \ell_e'(s)$ over all resources $e$ and all total loads $s > 0$ of feasible profiles.

\begin{proposition}\label[proposition]{prop:loads}
Every trajectory converges to the unique Nash equilibrium if the speeds are equal and $E \le \min\{3, 2 + 4 / (n - 1)\}$, or if the speeds are arbitrary and $E \le 2 \amin / \amax$.
\end{proposition}

We prove \cref{prop:loads} in \cref{app:prop:loads:proof}.
Since $E \le p - 1$ for the polynomials in \cref{thm:loads}, the first bound gives the convergence result for equal speeds and $n \ge 4$ users.
For $n \le 3$, condition~\eqref{eq:degree} allows $p - 1 > 3$, and the proof of \cref{thm:loads} uses the correction described above.

For different speeds, the condition $E \le 2 \amin / \amax$ holds for all affine delay functions with positive slopes.
For quadratic delays, it allows the fastest user to adjust twice as fast as the slowest.
We do not know the sharp bound on $E$ in terms of the ratio of the speeds.
For quadratic delays, however, we now remove the restriction on the speeds by comparing the best responses with future actions.

\subsubsection{Different Speeds}\label{sec:future:loads}

If the users can adjust at different speeds, the largest degree that guarantees convergence for any number of users is two instead of three.

\begin{theorem}\label{thm:future:loads}
Consider congestion games as in \cref{thm:loads} in which each delay is a nonconstant polynomial of degree at most two with nonnegative coefficients, and allow each user an additional continuous convex cost of her own load vector.
For all positive speeds, every trajectory converges to the unique Nash equilibrium.
Both the distance to the equilibrium and the Nash gap decay exponentially.
The same conclusions hold for delays of degree at most three if $\amax / \amin \le 4$.
There is a routing game on a directed acyclic network with cubic delays in which the unique Nash equilibrium is locally attracting and there is also an attracting periodic orbit for a choice of two distinct speeds.
\end{theorem}

To see where the different speeds enter the proof, consider a single resource with delay $\ell(S) = S^2 / 2$, and let $S = \sum_i x_i$ be the current load.
At her best response, user $i$ sends $b_i = x_i + \tau_i \dot x_i$ to the resource, so she evaluates the delay and its derivative at $S + \tau_i \dot x_i$.
The contribution of the delay to her marginal cost is
\[
    m_i = \frac{S^2}{2} + S x_i + (2 S + x_i) \tau_i \dot x_i
    + \frac32 \tau_i^2 \dot x_i^2 .
\]
The first two terms are the marginal cost at the current profile.
The last two depend on the change in the load if this user alone best responds.
Their coefficients involve $\tau_i$, so they can be very different for different users.
The proof in \cref{app:thm:future:loads:proof} bounds the contribution of these terms by using that the loads at each user's best response are nonnegative.

For quadratic delays, we integrate \eqref{eq:future:sign} over all $h > 0$ with weight $h^{-2-\delta}$ for a suitable $0 < \delta < 2/3$.
The singularity of this weight at zero is harmless.
On a resource with a purely quadratic delay and zero load, the best responses need not be Lipschitz continuous, but the velocities are always H\"older continuous with exponent $2/3$ by \eqref{eq:future:holder}.
Hence $x_i(t) - x_i(t+h) + h \dot x_i(t) = O(h^{1 + 2/3})$ as $h$ tends to zero.
In \cref{app:future:identity}, we express the resulting integral in terms of weighted averages of future actions and their derivatives.
Instead of comparing actions at pairs of times, we can then check a polynomial inequality that involves only these averages and derivatives on one resource.

If a user has an additional convex cost of her own loads, the comparison with her future actions contains the differences between the values of this cost at different times.
When we integrate over a time interval, these differences cancel except near the two ends of the interval (\cref{lem:future:ends}).

For cubic delays, we use an exponentially weighted average of future actions and add the resulting inequality to a bound on the derivative of the Nash gap.
The two inequalities together bound the integral of the squared velocities on every resource used at equilibrium (\cref{app:future:cubic}).
In both cases, the proof reduces to polynomial inequalities for a single user and a single resource.
We verify them by computer, subdividing the domain until the signs of the coefficients imply the inequality on each part.
We construct the example with a periodic orbit in \cref{sec:failure:cubic}.

\subsection{Congestion Games with User-Specific Affine Delays}\label{sec:gap:affine}

The delays in \cref{sec:gap:traffic} can differ across users by a constant toll, but an additional unit of traffic changes every user's delay by the same amount.
We now allow some users to be more sensitive to congestion than others.
Consider affine delays
\[
    \ell_{ie}(S) = A_{ie} + \beta_{ie} S, \qquad \beta_{ie} > 0 ,
\]
and fix $R \ge 1$ such that on each resource the largest slope is at most $R$ times the smallest.
We keep the general compact convex sets of nonnegative load vectors.
User $i$ may also pay a continuous convex private cost $\psi_i(x_i)$, which depends only on her own loads.

\begin{theorem}\label{thm:affine}
For $n \ge 2$ users and any given positive speeds, every trajectory in every such game converges to a Nash equilibrium if and only if
\begin{equation}\label{eq:affine:cut}
    \lfloor n^2 / 4 \rfloor (R + R^{-1} - 2) \le 4 (n + 1).
\end{equation}
Under strict inequality the equilibrium is unique, and the distance to it and the Nash gap decay exponentially.
At equality both rates are still exponential for polytopal action sets and polyhedral private costs, although the equilibrium need not be unique.
The characterization also holds if we restrict attention to routing on directed acyclic networks with the same origin and destination for all users, equal demands, $A_{ie} = 0$, and $\psi_i = 0$.
In this case the equilibrium edge loads are unique even at equality.
\end{theorem}

For example, the largest ratio allowed by \eqref{eq:affine:cut} is $7 + 4 \sqrt 3$ for two users.
For large $n$ it is $1 + 4 / \sqrt n + O(1 / n)$.
Multiplying all costs of one user by a positive constant does not change her best responses.
Hence it suffices that the bound holds after we multiply each user's costs by a constant of our choice, and differences that amount to a change in the unit of cost impose no restriction.

To see where the bound comes from, consider one resource and suppress its index.
The marginal cost from this resource alone is $A_i + \beta_i (S + x_i)$ for user $i$.
The quadratic form of the Jacobian of these marginal costs is
\[
    \sum_i \beta_i z_i^2 + \left(\sum_i \beta_i z_i\right) \left(\sum_i z_i\right).
\]
In the coordinates $\sqrt{\beta_i} z_i$, the smallest eigenvalue of the symmetric matrix representing this form is
\[
    1 + \frac{1}{2} \Big(n - \sqrt{\big(\textstyle\sum_i \beta_i\big) \big(\sum_i 1 / \beta_i\big)}\Big).
\]
The product under the square root is convex in each slope separately, so it attains its maximum at extreme slopes.
With $k$ slopes at one extreme and $n - k$ at the other, the product is $n^2 + k (n - k) (R + R^{-1} - 2)$.
Thus the worst case splits the users as evenly as possible between the two extremes, and the smallest eigenvalue is nonnegative in this case exactly when \eqref{eq:affine:cut} holds.

Under strict inequality, the quadratic form is positive definite on every resource, and at equality it can vanish along one line on each resource.
Since the marginal costs on distinct resources do not interact, the skew-symmetric part of their derivative vanishes as a bilinear form on the kernel of the quadratic form in both cases.
As explained after \cref{cor:graph}, every trajectory then converges to a point.
The proof is in \cref{app:affine}, and \cref{app:rates:affine} gives the sharp exponents under strict inequality, uniformly over games and speeds with a given minimum $\amin$.

If \eqref{eq:affine:cut} fails, we can choose the slopes on a resource such that the quadratic form is negative in some direction.
To construct a counterexample, we have to combine such directions on many resources into feasible changes of the flows on a network.
We give such a construction in \cref{sec:failure:affine}.

\paragraph{Other uses of the comparison with future actions.}
\Cref{lem:future} does not depend on the special form of congestion games.
In particular, we can apply it after replacing the players' costs by others with the same best responses.
Suppose that a player divides a fixed amount among several resources and that her cost is a sum of separate costs for the resources.
Whether she gains by moving a small amount from one resource to another depends only on which of the two marginal costs is larger.
Hence her best responses do not change if we apply the same increasing function to all her marginal costs.
For parallel links whose delays have a common power $d$, we take $d$th roots, which makes the marginal costs homogeneous of degree one in the loads (\cref{thm:future:power}).
A similar step works for Cournot competition in several markets (\cref{thm:future:markets}).
For Lottery Blotto, we take logarithms and obtain a bound on the budgets that guarantees convergence and does not depend on the speeds (\cref{thm:future:small}).

\section{Contraction under Budget Constraints}\label{sec:budget}

In many games, each player divides a fixed amount among several resources.
A buyer divides a budget among goods, and a user of a road network divides her traffic among parallel links.
If such a player increases the amount on one resource, she has to reduce the amounts on others.
In this section, we use this constraint to bound how much her best response changes when the other players change their actions.

Suppose that, given the actions of the other players, a player's utility is a sum of differentiable concave functions, one for each resource.
At a best response, her marginal utility is the same on all the resources she uses and no larger on the others.
This common value is the Lagrange multiplier of her budget constraint.
When the other players change their actions, we determine the change in her best response in two steps.
We first keep the multiplier fixed, so that the optimal amount on each resource depends only on what the other players do on this resource.
In general, the resulting amounts no longer add up to her budget.
We therefore adjust the multiplier until they do.
This second step either raises all the optimal amounts or lowers them all, possibly leaving some unchanged, and in total it makes up exactly for the surplus or shortfall left by the first step.

Bounds on the change in a best response are particularly useful when the players adjust at different speeds.
In the simplest cases, we measure the distance of each player's action from her equilibrium action and take the maximum over the players.
Suppose that the distance of every best response from the equilibrium is smaller than this maximum by a constant factor.
Then the maximum decays exponentially, whatever the speeds.

For routing on parallel links, we bound the sum of the absolute changes in a user's optimal loads.
For buyers whose preferences have a constant elasticity of substitution, we bound the largest change in the logarithms of a buyer's optimal bids.
If a buyer instead needs the goods in fixed proportions, her utility is not a sum of the form above, and we use a potential function (\cref{sec:budget:leontief}).

\subsection{Routing on Parallel Links}\label{sec:budget:route}

We first consider congestion games in which $n$ users send traffic from a common source to a common destination over $m$ parallel links.
User $i$ splits $d_i > 0$ units of traffic among the links, so
\[
    X_i = \left\{ x_i \in \R_{\ge 0}^m \,\middle|\, \sum_{e = 1}^m x_{ie} = d_i \right\}.
\]
As in equation~\eqref{eq:congestion}, she minimizes $\sum_e x_{ie} \ell_{ie}(S_e)$, where $S_e = \sum_i x_{ie}$ is the total load on link $e$ and $\ell_{ie}$ is her delay function on this link.
She takes into account that moving traffic to a link increases the delay for all the traffic she sends over this link.

In contrast to \cref{sec:gap:traffic}, we allow a different increasing convex delay function for each user and each link.
We assume that each $\ell_{ie}$ is continuously differentiable on $[0, \infty)$ and twice continuously differentiable on $(0, \infty)$ with $\ell_{ie}'(S) > 0$ for $S > 0$.
The marginal cost $\ell_{ie}(S_e) + x_{ie} \ell_{ie}'(S_e)$ is then strictly increasing in each of $x_{ie}$ and $S_e$ for $0 \le x_{ie} \le S_e$.
On parallel links, this implies that the Nash equilibrium is unique (see~\cite[Theorem~1]{orda1993competitive} and~\cite[Proposition~3.1]{richman2015uniqueness}).

\begin{theorem}\label{thm:route}
If there are two users or two links, then for all positive speeds the loads converge to the unique Nash equilibrium.
The same holds for any number of users and links if $\ell_{ie}(S) = \ell_i(S / q_e)$ for some functions $\ell_i$ and capacities $q_e > 0$.
In all three cases, both the distance to the equilibrium and the Nash gap decay exponentially.
If $S \ell''_{ie}(S) / \ell'_{ie}(S) \le E$ for all users, all links, and all feasible positive loads, then the distance is $O(e^{-\amin t / (2 + E)})$ and the Nash gap is $O(e^{-2 \amin t / (2 + E)})$.
\end{theorem}

We first explain how a user's best response changes and then use this in each of the three cases.

\paragraph{The change in a best response.}
Fix a user $i$ and a link, let $\ell$ be her delay function on this link, and let $s$ be the total load that the other users send over it.
We first keep the Lagrange multiplier $\lambda$ of her demand constraint fixed.
Her optimal load $b$ on this link then minimizes $b \ell(b + s) - \lambda b$ over $[0, d_i]$.
If $0 < b < d_i$, we have $\ell(b + s) + b \ell'(b + s) = \lambda$, and differentiating this equation gives
\[
    -\frac{\partial b}{\partial s}
    = \frac{\ell' + b \ell''}{2 \ell' + b \ell''} < 1 ,
\]
where the derivatives of $\ell$ are evaluated at $S = b + s$.
Thus she reduces her load by less than the other users add.
Where her optimal load equals zero or $d_i$, it is constant in $s$.

If $S \ell''(S) / \ell'(S) \le E$, then $-\partial b / \partial s \le K = (1 + E) / (2 + E)$.
Without such a bound, $-\partial b / \partial s$ might approach one as $S$ tends to zero.
However, we want to compare best responses with the equilibrium loads, and for this we need the calculation only at the equilibrium multiplier.
If this multiplier is at most $\ell(0)$, the optimal load is zero for every $s$.
Otherwise $S$ stays bounded away from zero, since the marginal cost tends to $\ell(0)$ as $S$ tends to zero.
Hence in every game there is a common $K < 1$ for these comparisons.

Now suppose that the other users change their loads from the equilibrium loads.
Their demands are fixed, so the changes in their combined loads on the links sum to zero.
At the equilibrium multiplier, user $i$'s optimal load on each link changes in the opposite direction, by at most $K$ times as much as the others' load.
Suppose that she then has to increase her multiplier to meet her demand, which can only raise her optimal loads.
In this case her optimal load can fall only on links where the others' load has risen, and by at most $K$ times this rise.
Hence the sum of the decreases in her optimal loads is at most $K$ times the sum of the increases in the others' loads.
If she has to lower her multiplier, the same argument bounds the sum of the increases in her optimal loads by $K$ times the sum of the decreases in the others' loads.
Both for her optimal loads and for the others' combined loads, the increases and the decreases have the same sum.
Thus in either case, the sum of the absolute changes in her optimal loads is at most $K$ times the sum of the absolute changes in the others' combined loads.

\paragraph{Two users.}
Let $D_i$ be the sum over the links of the absolute differences between user $i$'s loads and her equilibrium loads.
If there are only two users, the same sum for user $i$'s best response is at most $K D_j$, where $j$ is the other user.
Hence $\max\{D_1, D_2\}$ decays exponentially with exponent $\amin (1 - K)$.
Mertzios~\cite[Lemma~2]{mertzios2009fast} uses a related comparison for two users who best respond alternately.

\paragraph{Two links.}
Let $z_i$ be the difference between user $i$'s load on the first link and her equilibrium load there, and let $Z = \sum_i z_i$.
If the other users increase their load on the first link, they reduce it on the second link by the same amount.
Both changes can only lower user $i$'s optimal load on the first link, and by the bound above they lower it by at most $K$ times the increase.
The other users' combined load differs from its equilibrium value by $Z - z_i$, so her optimal load differs from its equilibrium value by $-k_i (Z - z_i)$ with $0 \le k_i \le K$.
Therefore
\[
    \dot z_i = -a_i \big[(1 - k_i) z_i + k_i Z\big] .
\]
If $Z \ge 0$, each positive $z_i$ decreases at a rate of at least $\amin (1 - K) z_i$.
If $Z \le 0$, the same holds for the absolute value of each negative $z_i$.
The sign of $Z$ also determines whether the positive or the negative $z_i$ have the larger sum in absolute value.
Hence
\[
    L = \max\left\{\sum_i [z_i]_+, \sum_i [-z_i]_+\right\}
\]
decays exponentially with exponent $\amin (1 - K)$.
On two links, the routing game is an aggregative game in the loads on the first link, with strategic substitutes.
Okuguchi and Yamazaki~\cite[Theorem~2]{okuguchi2008global}, \cite[Theorem~3]{okuguchi2014global} use $L^2 / 2$ as a Lyapunov function to prove global stability in such games.

\paragraph{Links that differ only in their capacities.}
If $\ell_{ie}(S) = \ell_i(S / q_e)$, each user splits her traffic in proportion to the capacities at equilibrium.
We apply the argument for two links to every pair of links $e$ and $f$, with loads measured per unit of capacity.
Let $z_i = x_{ie} / q_e - x_{if} / q_f$, which is zero at equilibrium, and define $L$ as above.
Instead of comparing a best response with the equilibrium, we compare a user's optimal loads on the two links with each other.
At a given multiplier, her optimal load per unit of capacity is the same nonincreasing function of the others' load per unit of capacity on both links.
The calculation above bounds the slope of this function, so the $z_i$ satisfy the same equation as for two links.
Since she has to send her full demand, her multiplier stays bounded away from $\ell_i(0)$, so we can again take $K < 1$.
Thus $L$ decays exponentially for each pair of links, and together these quantities bound the distance of all loads from the equilibrium (\cref{app:thm:route:proof}).

\paragraph{Examples of non-convergence.}
Without the restrictions in \cref{thm:route}, convergence can fail when the delay functions depend on the user.
For all prescribed speeds, there is a game with three users and four links that has an attracting periodic orbit.
On three links, four users suffice when the speeds are $(1, 1, 1, M)$ with $M > 32$, and $36$ users suffice when the speeds are equal (\cref{thm:cycle:route}).
The guarantee for two users does not extend to networks that combine links in series and in parallel (\cref{thm:cycle:series}).

\paragraph{Three or more users and links.}
With three users, our bound on the change in a best response says that user $i$'s best response is within distance $K (D_j + D_k)$ of her equilibrium loads, where $j$ and $k$ are the other two users.
This does not give a contraction, since $K \ge 1 / 2$.
However, an increase in traffic on one link must be offset by a decrease on another.
By keeping track of which links lose traffic and which gain it, we get the following bounds.

\begin{theorem}\label{thm:route:many}
Suppose $n \ge 3$ users route traffic on $m \ge 3$ parallel links with user-specific delays satisfying the smoothness assumptions above.
Let $E$ be a finite upper bound on $S \ell''_{ie}(S) / \ell'_{ie}(S)$ for all users, all links, and all feasible positive loads.
Then the loads converge exponentially to the unique Nash equilibrium if either of the following conditions holds.
\begin{enumerate}[label=(\roman*)]
\item The speeds are equal and
\[
    n (1 + E) \left(\sqrt{\frac{\lfloor (m + 1)^2 / 4 \rfloor}{m}} - 1\right) < 2 .
\]
\item There are three users and three links, $E \le 3$, and the speeds are arbitrary.
\end{enumerate}
The Nash gap also decays exponentially.
\end{theorem}

If the delays are polynomials with nonnegative coefficients, we can choose $E$ to be the largest degree minus one.
On three links with equal speeds, part~(i) then allows twelve users for affine delays, six for quadratic delays, four for cubic delays, and three for quartic delays.
Part~(ii) gives the last guarantee for all positive speeds.
We do not know whether the loads of three users on three links always converge for general increasing convex delays.

To prove the theorem, we describe the change in a user's best response more precisely.
Let $\Delta_e$ be the change in the other users' combined load on link $e$.
At a fixed multiplier, her optimal load on this link changes by $-k_e \Delta_e$ for some $k_e$ between $0$ and $K$.
Adjusting the multiplier then distributes the amount $\sum_e k_e \Delta_e$ among the links.
Each $k_e$ is a weighted average of $0$ and $K$, and we can view the second step as a weighted average of corrections that put the whole amount on a single link.
Thus the change in her best response is a weighted average of changes of the following simple form.
For some set $U$ of links and some link $h \notin U$, the load on each link $e \in U$ changes by $-K \Delta_e$, the load on $h$ changes by $K \sum_{e \in U} \Delta_e$, and the loads on all other links stay the same.
We can assume that $h \notin U$, because removing $h$ from $U$ would not affect the result.

For part~(i), we bound the norm of each of these linear maps, and the same bound then holds for their averages.
For part~(ii), we use that there are only eight such maps on three links.
If $U$ is empty, we get the zero map.
If $U$ contains one link, there are six choices for this link and $h$.
If $U$ contains two links, all three choices give the same map $\Delta \mapsto -K \Delta$, because the changes $\Delta_e$ sum to zero.
It then suffices to bound the derivative of the sum of the users' squared distances from their equilibrium loads, each divided by her speed, for every choice of one of the eight maps for each user.
This is a finite calculation that we verify by computer (\cref{app:route:many}).

\paragraph{Different pairs of links.}
With three users, the guarantee for two links extends to users who have different pairs of links.
Suppose that each of three users splits her traffic between two parallel links, possibly a different pair for each user.
The load on her first link determines her action, so this is a game with scalar actions.
If one user moves $h$ units of traffic from one of her links to the other, the optimal load of any other user on each link changes by at most $h$.
Indeed, suppose that the optimal load of another user rises by more than $h$ on one of her links.
Then the total load on this link rises and the total load on her other link falls.
Her marginal cost therefore rises on the first of these links and falls on the second.
At her old optimum she used the second link, so its marginal cost was at most that of the first.
At her new optimum she uses the first link, so its marginal cost is at most that of the second, which is a contradiction.
Hence the bounds in \eqref{eq:area:graph} hold with $C_{ij} = 1$ for all $i \ne j$.
Deleting one of the three users leaves a matrix of spectral radius one, so by \cref{thm:influence} the loads converge for all positive speeds.

\paragraph{Different travel times without congestion.}\label{sec:budget:quartic}
Suppose that all users face the same delay on a link, given by
\[
    \ell_e(S) = c_e + d_e S^r, \qquad c_e \ge 0, \quad d_e > 0 .
\]
An important example is the Bureau of Public Roads formula $\ell_e(S) = c_e [1 + 0.15 (S / q_e)^4]$, where $c_e$ is the travel time without congestion and $q_e$ is the capacity of link $e$~\cite[Chapter~4]{pasumarthy2023approaches}.
The capacities enter only through the delays and do not restrict the loads.
If the constants $c_e$ differ, the links do not differ only in their capacities, so the last part of \cref{thm:route} does not apply, even though the exponent is the same on all links.

\begin{theorem}\label{thm:quartic}
For any number of users and links, the loads converge to the unique Nash equilibrium in either of the following cases.
\begin{enumerate}[label=(\roman*)]
\item All users have the same demand, the speeds are arbitrary, and $1 \le r \le 9$.
\item The demands are arbitrary, $\amax / \amin \le 5 / 2$, and $r = 4$.
\end{enumerate}
In both cases, the distance to the equilibrium and the Nash gap decay exponentially.
For $r = 4$ and arbitrary demands and speeds, the same conclusions hold for all initial profiles sufficiently close to the equilibrium.
\end{theorem}

We explain the proof for equal demands.
At a best response, the marginal cost of routing an additional unit is the same on all links that the user uses.
Let $M$ be the largest such marginal cost over all users and all limit points of the trajectory, and let $R_e = ((M - c_e)_+ / d_e)^{1 / r}$, which is the load at which the delay on link $e$ reaches $M$ if $c_e < M$.
We first show that at every limit point, the total load on link $e$ is at most $R_e$.
Consider a complete trajectory in the limit set through a point at which this total load attains its maximum over the limit set.
If the maximum exceeded $R_e$, the delay on the link would exceed $M$.
Every user who sends traffic over the link would then reduce it, and no other user would start using it.
The total load would decrease at its maximum, which is a contradiction.

The sum of these bounds is not much larger than the total demand.
Indeed, the first-order conditions of a user and a limit point for which $M$ is attained give
\[
    \sum_e R_e \le \Big(1 + \frac rn\Big)^{1 / r} \sum_i d_i .
\]
There is no traffic on links with $R_e = 0$, and we omit them.
Now consider the sum of the squared loads $x_{ie}^2 / 2$, weighted by $1 / (a_i R_e)$.
The part of this sum that belongs to link $e$ grows at a rate of at most $R_e H(S_e / R_e)$, where $H$ is a concave function with $H(0) = 0$ that is negative above $(1 + r / n)^{-1 / r}$.
By Jensen's inequality and the bound on $\sum_e R_e$, the sum over all links is nonincreasing on the limit set and strictly decreasing except at the equilibrium.
Hence the limit set consists of the equilibrium alone.

With different demands, let $\lambda$ be the largest of the users' multipliers at their current best responses, and let $\lambda^*$ be the largest of their multipliers at equilibrium.
Neither of these numbers depends on the link.
Since the total demand is fixed, we have $\sum_e (\lambda - \lambda^*)(S_e - S_e^*) = 0$, where $S_e^*$ is the total load on link $e$ at equilibrium.
On each link, we prove an inequality that contains the term $(\lambda - \lambda^*)(S_e - S_e^*)$.
When we sum over the links, these terms cancel, and we obtain that a function that measures how far the individual and total loads are from the equilibrium decreases.
To prove these inequalities, we check the signs of finitely many polynomial coefficients by computer (\cref{app:quartic}).
\Cref{app:rates:links} gives the rates.

\paragraph{Delays with a common power.}\label{sec:future:power}
Finally, suppose that the delay on each link is a power of an affine function of the traffic, with the same exponent $d$ on all links.
In this paragraph, $c_e$ is a scale factor and not the travel time without congestion.
A different argument then allows all exponents $d \ge 1$, arbitrary demands and speeds, and users who have access to different links.

\begin{theorem}\label{thm:future:power}
Let $d \ge 1$, and suppose that each user splits a fixed demand among the parallel links available to her, possibly subject to upper bounds on her loads on individual links.
Suppose that the delay on link $e$ is $(c_e (S_e + B_e))^d$ with $c_e > 0$, where $S_e$ is the total traffic sent by the users and $B_e \ge 0$ is background traffic.
Assume that every user can meet her demand.
Then for all positive speeds, every trajectory converges to the unique Nash equilibrium.
Both the distance to the equilibrium and the Nash gap decay exponentially.
\end{theorem}

In particular, the theorem covers the delays $c + d_e S^r$ with $r \ge 1$ and the same constant $c$ on all links.
Subtracting $c$ has no effect on the best responses since each user's total demand is fixed, and the remaining delays have the required form with $B_e = 0$.

The proof uses the comparison with future actions from \cref{sec:future}.
Let $b$ be a user's load on a link, and let $T$ be the total load on this link, including $b$ and the background traffic.
Her marginal cost is $c_e^d T^{d - 1} (T + d b)$.
As we explained at the end of \cref{sec:future}, her best responses do not change if we apply the same increasing function to all her marginal costs.
We take $d$th roots and obtain
\begin{equation}\label{eq:future:root}
    c_e F(T, b), \qquad F(T, b) = T (1 + d b / T)^{1 / d}, \qquad F(0, 0) = 0 .
\end{equation}
These transformed marginal costs are homogeneous of degree one in $T$ and $b$, just like the marginal cost $c_e (T + b)$ for a linear delay.
We then apply \cref{lem:future} to the game whose costs are the integrals of the transformed marginal costs (\cref{app:thm:future:power:proof}).

\subsection{Trading Post with CES Preferences and Network Slicing}\label{sec:budget:ces}

In the Trading Post mechanism~\cite{feldman2009proportional}, $n$ buyers bid for $m$ divisible goods, each available in unit supply.
Buyer $i$ divides a budget $B_i > 0$ among the goods.
If she bids $x_{ij}$ on good $j$, she receives the amount
\[
    p_{ij} = \frac{x_{ij}}{\sum_k x_{kj}}
\]
of this good, so each good is divided in proportion to the bids.
If a good receives no bids, we divide it equally among the buyers.
Feldman, Lai, and Zhang~\cite[Section~2]{feldman2009proportional} leave such a good unallocated.
For the preferences in \eqref{eq:ces} below, this makes no difference to our results, since every good receives bids at every equilibrium and along every trajectory that we consider.

A buyer who needs several goods may derive more value from an additional unit of a good of which she has very little.
We study preferences with constant elasticity of substitution (CES), represented by
\begin{equation}\label{eq:ces}
    u_i(x) = \sum_{j = 1}^m v_{ij} f_{\alpha_i}(p_{ij}),
    \qquad
    f_\alpha(p) =
    \begin{cases}
        (p^{1 - \alpha} - 1) / (1 - \alpha) & \text{if } \alpha \ne 1,\\
        \log(p) & \text{if } \alpha = 1,
    \end{cases}
\end{equation}
where $v_{ij} > 0$ and $\alpha_i \ge 0$.
We define $f_{\alpha_i}(0)$ by its limit from the right, which is $-\infty$ for $\alpha_i \ge 1$.
The marginal value of a share $p$ of good $j$ is $v_{ij} p^{-\alpha_i}$.
For instance, if two goods have the same coefficient $v_{ij}$ and the buyer receives twice as much of the first good as of the second, the marginal value of the second is $2^{\alpha_i}$ times that of the first.
For $\alpha_i > 0$, the elasticity of substitution between any two goods is $1 / \alpha_i$.
The functions $f_\alpha$ are the $\alpha$-fair utility functions used to allocate network capacity~\cite{mo2000fair}, so we call $\alpha_i$ the \emph{fairness parameter} of buyer $i$.
For $\alpha_i = 1$, which corresponds to proportional fairness, the buyer maximizes a weighted geometric mean of the amounts she receives.
For $\alpha_i = 0$, we recover linear valuations up to an additive constant.
If all valuations are linear, the game is Lottery Blotto, which we study in \cref{sec:further:blotto}.

One application is \emph{network slicing}~\cite{caballero2019network}.
Several operators share the capacity available at a collection of base stations.
Each operator divides a budget among the stations to obtain capacity for its customers.
With one customer per operator at each station, the coefficient $v_{ij}$ depends on the priority and transmission rate of operator $i$'s customer at station $j$, and $\alpha_i$ is the operator's fairness parameter.

We ask which fairness parameters guarantee convergence for every number of buyers and goods, assuming that each buyer initially makes a positive bid on every good.
In the network slicing model, Caballero, Banchs, de Veciana, and Costa-P\'erez~\cite[Assumption~1 and Theorem~2]{caballero2019network} show that discrete best-response dynamics converge if at least two operators share each base station and every operator has a fairness parameter $\alpha_i \in [1, 2]$.
Their result holds both when the operators update simultaneously and when they update one at a time in the same fixed order each round.
We use their idea of comparing ratios of bids~\cite[Lemma~3]{caballero2017network} to bound the distance to the equilibrium when the buyers adjust continuously at different speeds.

For parameters larger than two, our guarantees depend on the shares that the buyers receive or on how much they disagree about the relative values of the goods.
We measure the disagreement by the largest factor by which two buyers' relative values for two goods differ, i.e.,
\[
    \Gamma = \max_{i, k, j, \ell} \frac{v_{ij} / v_{i\ell}}{v_{kj} / v_{k\ell}} .
\]
If all buyers have the same relative values, then $\Gamma = 1$.

\begin{theorem}\label{thm:ces}
Suppose that at least one of the following conditions holds.
\begin{enumerate}[label=(\roman*)]
    \item Every buyer has $\alpha_i \in [1, 2]$.
    \item Every buyer has $\alpha_i \ge 1$, and at some Nash equilibrium no buyer receives more than three-quarters of any good.
    \item Every buyer has $\alpha_i \ge 2$, and $\Gamma \le 2^{1 + \min_i \alpha_i}$.
\end{enumerate}
Then the Nash equilibrium is unique, and for all positive speeds the bids converge to it from every initial profile with positive bids.
Both the distance to the equilibrium and the Nash gap decay exponentially.

For every $\alpha \in [0, \infty) \setminus [1, 2]$, there is a market in which every buyer has fairness parameter $\alpha$, the Nash equilibrium is unique, and there is an attracting periodic orbit when the speeds are equal.
\end{theorem}

\paragraph{Fairness parameters between one and two.}
The endpoints of the interval in part~(i) come from two bounds on how a buyer's marginal utility changes with her bid.
Let $s$ be the other buyers' total bid on a good, and let $b$ be the bid of buyer $i$ on this good, for which she has the coefficient $v$ in \eqref{eq:ces}.
Her marginal utility is
\[
    \frac{v s}{b^{\alpha_i} (s + b)^{2 - \alpha_i}} .
\]
The absolute value of its elasticity with respect to $b$ is
\[
    H = \alpha_i + (2 - \alpha_i) \frac{b}{s + b},
\]
which lies in $[1, 2]$ if $\alpha_i$ does.
If we multiply both $s$ and $b$ by $t > 0$, the marginal utility is divided by $t$.
Its elasticity with respect to $s$ is therefore $H - 1$.

Now suppose that the other buyers change their bids.
We compare buyer $i$'s best responses to the old and the new totals by interpolating linearly between the logarithms of these totals.
On good $j$, let $s_j$ be the other buyers' total along this path, $b_j$ the optimal bid, and $H_j$ the value of $H$ at this bid.
Let $Y_j$ and $Z_j$ be the rates of change of $\log s_j$ and $\log b_j$ along the path, and let $c$ be the rate of change of $-\log \lambda$, where $\lambda$ is the Lagrange multiplier of her budget constraint.
At her best response, the marginal utility on every good equals $\lambda$, and her bids add up to her budget.
Differentiating these conditions gives
\[
    (H_j - 1) Y_j - H_j Z_j = -c, \qquad \sum_j b_j Z_j = 0 .
\]
Solving for $Z_j$ and $c$, we obtain
\begin{equation}\label{eq:log}
    Z_j = \Big(1 - \frac{1}{H_j}\Big) Y_j + \frac{c}{H_j}, \qquad
    c = -\frac{\sum_j (b_j / H_j) (H_j - 1) Y_j}{\sum_j b_j / H_j} .
\end{equation}
The first term of $Z_j$ is the change at a fixed multiplier, and the second is the effect of adjusting the multiplier.

If the totals change, then $|Z_j| < \max_k |Y_k|$ for every good $j$.
To show this, we use the two bounds on $H_j$ separately.
Since $H_j \ge 1$, each $Z_j$ is a weighted average of $Y_j$ and $c$ with a positive weight on $c$, so it suffices to show that $|c| < \max_k |Y_k|$.
By \eqref{eq:log}, $c$ is itself an average, with positive weights, of the numbers $-(H_j - 1) Y_j$.
Since $H_j \le 2$, their absolute values are at most $\max_k |Y_k|$.
Moreover, some of these numbers are positive and some are negative.
Indeed, the old and the new totals have the same sum over the goods, so $Y$ has entries of both signs, and $H_j > 1$ at an optimal bid.
Hence their average is strictly smaller than $\max_k |Y_k|$ in absolute value.

In \cref{app:thm:ces:proof} we bound the ratio of $\max_j |Z_j|$ to $\max_k |Y_k|$ by a constant less than one on compact sets of positive bids.
If each bid is within a factor $r > 1$ of its equilibrium value, so is each total of the other buyers' bids.
Integrating the bound along the path shows that every optimal bid is then within a strictly smaller factor of its equilibrium value.
This gives exponential convergence for all positive speeds, as explained at the beginning of the section.

For a common parameter $\alpha \in (1, 2]$, the largest exponent for the distance to the equilibrium that holds in all markets with $n$ buyers is of order $\amin \min\{\alpha - 1, 2 - \alpha + 1 / n\}$ (\cref{prop:rates:ces}).
Thus for $1 < \alpha < 2$ it does not vanish as the number of buyers grows, whereas for $\alpha = 2$ it is of order $\amin / n$.

If $\alpha$ lies outside $[1, 2]$, one of the two bounds on $H$ fails.
In \cref{sec:failure:markets} we explain how a chain of buyers can then amplify changes in bids.

\paragraph{Shares at equilibrium.}
When $\alpha_i > 2$, the bound $H_j \le 2$ no longer holds.
For parts~(ii) and~(iii), we use the budget constraint in a different way.
At buyer $i$'s best response, her marginal utility is the same number $\lambda_i$ on every good, and at equilibrium it is the same number $\lambda_i^*$ on every good.
Consider any function of the ratio $\lambda_i / \lambda_i^*$, multiply it by the difference between her optimal bid and her equilibrium bid on each good, and sum over the goods.
The sum is zero, because the bids add up to her budget in both cases.
We can therefore add such terms when we compare the optimal bids with the other buyers' bids good by good.

For a bid whose ratio to its equilibrium value is $r$, we measure the deviation by $r - 1 - \log r$.
We weight each good by the buyer's equilibrium bid times the other buyers' combined equilibrium share.
We compare these deviations in two steps.
First, for each buyer, the weighted sum of the deviations of her optimal bids is at most the same sum for the other buyers' total bids.
Here we add the terms that involve $\lambda_i / \lambda_i^*$.
Second, each such total is a sum of individual bids, so by Jensen's inequality, the sum over all buyers is at most the same sum for the current bids.
The sum for the best responses is strictly smaller than that for the current bids unless the buyers are already at equilibrium.
Dividing each buyer's weights by her speed then gives a Lyapunov function for the dynamics.
For part~(ii), we use the function $1 - (\lambda_i / \lambda_i^*)^{1 / \alpha_i}$.
The bound of three-quarters is needed only at equilibrium, and a buyer can receive more than this share along the trajectory.

We can sometimes check the condition in part~(ii) without computing the equilibrium.
Suppose that two buyers have the same budget, values, and fairness parameter.
If the total bid on good $j$ is $S_j$ and one of these buyers receives the share $p$, then her marginal utility on this good is $v_{ij} (1 - p) / (S_j p^{\alpha_i})$, which is strictly decreasing in $p$.
If one of the two buyers had a larger multiplier at equilibrium, she would receive a smaller share of every good than the other, which contradicts that their budgets are equal.
Thus their equilibrium shares coincide and are at most one-half.
If every buyer has such a counterpart, part~(ii) applies whenever every $\alpha_i \ge 1$.

\paragraph{Disagreement about relative values.}
A buyer with almost the entire budget may receive nearly all of every good.
For part~(iii), we therefore compare the shares that she leaves to the other buyers on different goods.
Fix a buyer $i$, and suppose that at equilibrium the other buyers together receive more than twice as large a share of good $j$ as of good $\ell$.
Then some buyer $k \ne i$ receives more than twice as large a share of good $j$ as of good $\ell$.
Let $S_j$ and $S_\ell$ be the total bids on the two goods.
Since each buyer's marginal utilities on the two goods are equal, we get
\[
    \frac{v_{ij}}{v_{i\ell}} < \frac{1}{2} \cdot \frac{S_j}{S_\ell},
    \qquad
    \frac{v_{kj}}{v_{k\ell}} > 2^{\alpha_k} \cdot \frac{S_j}{S_\ell} .
\]
For buyer $i$, the smaller share of good $j$ and the larger combined share of the other buyers both raise the marginal utility of a bid on $j$ relative to $\ell$, which gives the first inequality.
For buyer $k$, the ratio of her own shares alone gives the factor $2^{\alpha_k}$.
Together, these inequalities contradict the bound on $\Gamma$.
Thus for each buyer, the combined share of the other buyers varies by at most a factor of two across goods.
In \cref{app:thm:ces:proof} we use this bound and the logarithm of $\lambda_i / \lambda_i^*$ to obtain the same comparison of bids as in part~(ii).

For any number of buyers, under either (ii) or (iii), the distance to the equilibrium decays with exponent $\amin / \max\{6, \max_i \alpha_i\}$, and the Nash gap decays with twice this exponent (\cref{prop:rates:ces:shares}).
Both exponents are sharp if $\max_i \alpha_i \ge 6$.

\subsection{Trading Post with Perfect Complements}\label{sec:budget:leontief}

A buyer who sends data along a fixed route needs capacity on \emph{every} link of the route.
If buyer $i$ needs $d_{ij} > 0$ units of each good $j$ in a nonempty set $J_i$ per unit of service, her utility is
\begin{equation}\label{eq:leontief}
    U_i(x) = \min_{j \in J_i} \frac{p_{ij}}{d_{ij}} .
\end{equation}
These are Leontief preferences, also called perfect complements.
We restrict each buyer to bidding on the goods she needs.
As in Br{\^a}nzei, Gkatzelis, and Mehta~\cite[Section~4]{branzei2017nash}, a good with no bids is left unallocated in this version of Trading Post.
This convention matters because all bids on a good may tend to zero.

We compare the outcome with the corresponding Fisher market, in which buyers take prices as given and buy the best bundles they can afford.
At an equilibrium of the Fisher market, the purchases exhaust the supply of every good with a positive price, and the total purchases of any other good are at most its supply.
In Trading Post, by contrast, a buyer takes into account that changing her bid changes the total spending on a good.
When at least two buyers need each good, Br{\^a}nzei, Gkatzelis, and Mehta~\cite[Theorem~4.3]{branzei2017nash} show that a Nash equilibrium exists if and only if the Fisher market has equilibrium prices that are positive on all goods.
Their model allows bids on goods that a buyer does not need, but no buyer makes such a bid at an equilibrium.
Indeed, every buyer has positive utility at an equilibrium, so each good receives positive bids from at least two buyers who need it.
Moving any spending from other goods to the goods she needs would then strictly increase a buyer's utility.

\begin{theorem}\label{thm:leontief}
Suppose that each good is needed by at least two buyers and that every buyer initially bids a positive amount on every good she needs.
Then for all positive speeds, the bids converge to a single profile.
If a Nash equilibrium exists, the limit is a Nash equilibrium and both the distance to the limit and the Nash gap decay exponentially.
Otherwise both are $O(1/t)$ along the trajectory, and this order is sharp for the distance to the limit.
In both cases, the buyers' utilities along the trajectory converge to their utilities in the equilibrium of the Fisher market, and the vector of total expenditures on the goods converges to a vector of equilibrium prices of the Fisher market.
A good has positive total expenditure in the limit if and only if it has a positive price in some equilibrium of the Fisher market.
\end{theorem}

If no Nash equilibrium exists, all bids on some good tend to zero.
Since a good with no bids is not allocated, a buyer who needs this good gets zero utility at the limiting profile.
Along the trajectory, however, the buyers still divide the good among themselves, and the utility of each buyer tends to a positive value.

To prove the theorem, we use the following property of the best responses.
When the other buyers' spending is positive on every good that buyer $i$ needs, her best response gives her the same ratio $p_{ij} / d_{ij}$ for all goods $j \in J_i$.
This lets us show that the dynamics decrease a potential function that Cheung, Cole, and Tao~\cite[Section~6]{cheung2018dynamics} use for proportional response dynamics in Fisher markets.
The main difficulty is to show that a good has positive total expenditure in the limit whenever it has a positive price in some equilibrium of the Fisher market.
For any equilibrium prices, we bound from below a weighted sum of the logarithms of the bids on the goods with positive prices, so that no such bid can tend to zero (\cref{app:thm:leontief:proof}).

\paragraph{Other uses of these arguments.}
We use the budget constraint in a similar way for two models in \cref{sec:further}.
In Lottery Blotto, a player's optimal expenditure on a battlefield can be zero, so we cannot compare logarithms.
If the players agree on the relative values of the battlefields, we instead compare their expenditures per unit of value on every pair of battlefields (\cref{thm:balanced}).
In charitable giving, the individual gifts need not move toward any one equilibrium.
We show that the total funding of each project converges, and then use the changes in the totals to bound how much each donor can still move (\cref{prop:gifts,thm:gifts}).

\section{Further Applications}\label{sec:further}

In this section, we study three applications for which we need several of the techniques.

The first is Lottery Blotto, which is the same game as Trading Post with linear valuations.
Convergence can fail in this game, and we ask which restrictions on the values and the budgets guarantee it.
With two battlefields, each player chooses a scalar action, and we can use the arguments for aggregative games.
With more battlefields, we assume that the players agree to some extent on the relative values of the battlefields or that each of them has a small fraction of the total budget.

The second is Cournot competition.
In a single market, a firm's incentives depend only on the total output and its own share of it, and we use the Lyapunov function based on spherical inversion.
If the firms compete in several markets, each firm also has to divide its output among the markets, and we compare the best responses with future actions.

The third is charitable giving.
Here the donors can often reach the same total funding of the projects in many ways.
We first show that the total funding of each project converges and then bound how much the individual gifts can still change.

\subsection{Lottery Blotto and Trading Post with Linear Valuations}\label{sec:further:blotto}

By \cref{thm:ces}, the dynamics of Trading Post converge if all fairness parameters lie between one and two, and they can fail to converge for every common parameter outside this interval.
We now study linear valuations, i.e., the parameter zero.
In this case, a buyer's optimal bid on a good can be zero even when all other buyers bid on it, so we cannot compare logarithms of bids as in \cref{sec:budget:ces}.
The game is also known as Lottery Blotto, and we use the language of this game from now on.

\subsubsection{The Model}\label{sec:model:blotto}

In Lottery Blotto~\cite{duffy2015stochastic,li2022lottery}, each player competes for several prizes subject to a single budget constraint.
There are $m \ge 2$ battlefields.
Player $i$ has a budget $B_i > 0$ and assigns a value $v_{ij} > 0$ to winning battlefield $j$.
Her action is an allocation $x_i = (x_{i1}, \ldots, x_{im})$ of her budget among the battlefields, i.e.,
\[
    X_i = \left\{ x_i \in \R_{\ge 0}^m \,\middle|\, \sum_{j = 1}^m x_{ij} = B_i \right\}.
\]
Each battlefield is a separate lottery contest, which player $i$ wins with probability proportional to her expenditure $x_{ij}$ on it.
Her utility is the expected sum of her values for the battlefields she wins.
Thus
\begin{equation}\label{eq:blotto}
    p_{ij} = \frac{x_{ij}}{\sum_k x_{kj}},
    \qquad u_i(x) = \sum_{j = 1}^m v_{ij} p_{ij},
\end{equation}
where $p_{ij} = 1 / n$ if nobody spends on battlefield $j$.
If we interpret the battlefields as goods, the expenditures as bids, and the winning probabilities as shares of the goods, we obtain Trading Post with linear valuations.
All results of this subsection therefore apply to both games.

We also consider a generalization in which player $i$'s expenditure on battlefield $j$ gives her a \emph{score} $f_{ij}(x_{ij})$, and she wins the battlefield with probability proportional to her score.
The score corresponds to the impact in \cref{sec:inv:contest}, and as there, we assume that each $f_{ij}$ is continuous, strictly increasing, and concave with $f_{ij}(0) = 0$.
The budget constraint continues to apply to the expenditures themselves.
Unless we mention scores, we assume that $f_{ij}(x_{ij}) = x_{ij}$.
The winning probabilities then do not change if we multiply all expenditures by the same constant, so we normalize the total budget $\sum_i B_i$ to one unless we specify the budgets.

\paragraph{Best responses.}
Let $s_{ij} = \sum_{k \ne i} x_{kj}$ be the total expenditure of player $i$'s opponents on battlefield $j$.
If $s_{ij} > 0$, player $i$'s marginal utility of spending on this battlefield is $v_{ij} s_{ij} / (s_{ij} + x_{ij})^2$, which is strictly decreasing in $x_{ij}$.
At a best response, it is the same on all battlefields on which she spends and no larger on the others.
Thus if her opponents spend on every battlefield, her unique best response is
\begin{equation}\label{eq:blotto:response}
    b_{ij} = \big(c_i \sqrt{v_{ij} s_{ij}} - s_{ij}\big)_+ ,
\end{equation}
where $c_i > 0$ is chosen such that these amounts add up to her budget, and $1 / c_i^2$ is the Lagrange multiplier of her budget constraint.
In particular, she spends nothing on battlefields on which her opponents spend a lot relative to her value.

If no opponent spends on a battlefield, a player can win it with an arbitrarily small positive expenditure, and a best response may fail to exist.
In all convergence results of this subsection, we therefore assume that initially at least two players spend a positive amount on each battlefield.
These two players can be different for different battlefields.
By \eqref{eq:average}, their expenditures remain positive at every finite time, so the best responses always exist.

We also have to exclude that the spending on some battlefield tends to zero.
When player $i$'s opponents spend very little on a battlefield, she can win it with probability close to one at very little cost.
In \eqref{eq:blotto:response}, as $s_{ij}$ tends to zero, her optimal expenditure $b_{ij}$ also tends to zero, but the ratio $b_{ij} / s_{ij}$ tends to infinity.
Since the ratio tends to infinity, no battlefield becomes empty in the limit.
Since the optimal expenditure itself tends to zero, a player would withdraw almost all of her expenditure from a battlefield that her opponents abandon.
Hence there is also no limit point at which only one player spends on a battlefield.
In \cref{lem:blotto:limits} we prove, also for general scores, that at every limit point at least two players spend positive amounts on each battlefield.

\paragraph{Overview of the results.}
With two players and two battlefields, the dynamics always converge.
For all other numbers of players and battlefields and all prescribed speeds, there is a game with a unique Nash equilibrium and an attracting periodic orbit (\cref{thm:cycle:blotto}).
We therefore look for conditions on the values and the budgets that guarantee convergence.
\Cref{tab:blotto} summarizes our results.

\begin{table}[tbp]
\centering\small
\renewcommand{\arraystretch}{1.2}
\begin{tabularx}{\linewidth}{@{}YL{0.2\linewidth}L{0.2\linewidth}@{}}
\toprule
Condition on the game & Speeds & Result\\
\midrule
\multicolumn{3}{@{}l}{\emph{Convergence to a Nash equilibrium}}\\
Two players and two battlefields & arbitrary & \cref{cor:two}\\
Two battlefields, and no budget above $1 / 3$ & arbitrary & \cref{thm:equal}(i)\\
Proportional values & equal, or two players & \cref{cor:common}\\
Proportional values, and all budgets between $1 / 14$ and $0.81$ or within five percent of the largest & arbitrary & \cref{thm:balanced}\\
Nearly proportional values & nearly equal, or two players & \cref{thm:values}\\
Two players with equal budgets whose relative values differ by at most a factor of two & arbitrary & \cref{thm:disagreement}\\
No budget above $(\amin / \amax)^2 / (64 m \Lambda)$ & arbitrary & \cref{thm:small}\\
No budget above $c_\Lambda m^{-\Lambda}$, where $\Lambda > 1$ & arbitrary & \cref{thm:future:small}\\
\midrule
\multicolumn{3}{@{}l}{\emph{Unique and locally attracting equilibrium}}\\
Two battlefields, and $A + B + A B \le 1$ for the two largest budgets $A$ and $B$ & arbitrary & \cref{thm:equal}(ii)\\
No winning probability above $0.8298$ at one equilibrium, which is strictly complementary (\cref{sec:further:shares}) & arbitrary & \cref{thm:shares}\\
\bottomrule
\end{tabularx}
\caption{Sufficient conditions for convergence in Lottery Blotto with total budget one.
The values are proportional if the players agree on the relative values of the battlefields.
The number $\Lambda$ bounds the ratio between a player's values for two battlefields, and $c_\Lambda > 0$ depends only on $\Lambda$.}\label{tab:blotto}
\end{table}

\subsubsection{Two Battlefields}\label{sec:inv:equal}

With two battlefields, a player's expenditure on the first battlefield determines her expenditure on the second, and the same is true for the total expenditure of her opponents.
Thus Lottery Blotto with two battlefields is an aggregative game with scalar actions.

\paragraph{Two players.}
A player has no best response if her opponent spends nothing on one of the battlefields.
However, as the opponent's expenditure on a battlefield tends to zero, so does her own optimal expenditure there.
We can therefore extend the best responses continuously and apply \cref{thm:plane}.
By \cref{lem:blotto:limits}, the expenditures of both players stay away from zero, so the limit is an equilibrium of the original game.

\begin{corollary}\label[corollary]{cor:two}
In Lottery Blotto with two players and two battlefields, for all positive budgets, values, and speeds, the expenditures converge to a Nash equilibrium at which all expenditures are positive.
The same holds for general scores $f_{ij}$.
\end{corollary}

We give the details in \cref{app:cor:two:proof}.
Which equilibrium the players reach can depend on who adjusts faster.
Consider budgets of one for both players, values $(6, 1)$ for the first player, and values $(1, 6)$ for the second.
Let both players initially spend half their budgets on each battlefield.
This game has three Nash equilibria.
For each ordering of the speeds, the table gives the equilibrium that the players reach, as their expenditures $(x, y)$ on the first battlefield, and the resulting utilities.
\begin{center}
\begin{tabular}{@{}lll@{}}
\toprule
Speeds & $(x, y)$ & $(u_1, u_2)$\\
\midrule
$a_1 < a_2$ & $(27/35, 3/35)$ & $(28/5, 49/10)$\\
$a_1 = a_2$ & $(6/7, 1/7)$ & $(37/7, 37/7)$\\
$a_1 > a_2$ & $(32/35, 8/35)$ & $(49/10, 28/5)$\\
\bottomrule
\end{tabular}
\end{center}
When the speeds are equal, the line $x + y = 1$ through the initial profile is invariant, and the players converge to the equilibrium $(6/7, 1/7)$.
This equilibrium is a saddle, and the line is its stable manifold.
Any difference in speeds takes the trajectory off this line, and the players converge to one of the other two equilibria.
Thus even an arbitrarily small increase in one player's speed reduces her limiting utility by $37/7 - 49/10 = 27/70$.
\Cref{app:selection} proves these claims.

\paragraph{Any number of players.}
With three or more players, the dynamics can have an attracting periodic orbit even when the speeds are equal (\cref{thm:cycle:blotto}).
We now give conditions on the budgets that guarantee convergence whatever the players' values are.
Let $A \ge B$ be the two largest budgets.

\begin{theorem}\label{thm:equal}
In Lottery Blotto with two battlefields, the following statements hold.
\begin{enumerate}[label=(\roman*)]
\item If $A \le 1 / 3$, the expenditures converge to the unique Nash equilibrium for all positive values and speeds.
\item For given budgets, every choice of positive values and speeds leads to a unique and locally exponentially stable Nash equilibrium if and only if
\begin{equation}\label{eq:fields:budget}
    A + B + A B \le 1 .
\end{equation}
If this condition fails, there are values giving at least three equilibria, one of which is unstable for every choice of speeds.
\end{enumerate}
\end{theorem}

Together with \cref{cor:two}, part~(i) covers equal budgets for every number of players.
If all we know is an upper bound on the largest budget, the sharp bound for uniqueness and local exponential stability is $\sqrt 2 - 1$.
We do not know whether this bound suffices for global convergence.

For $A \le 1 / 3$, the distance to the equilibrium is $O(e^{-\amin t / 2})$ and the Nash gap is $O(e^{-\amin t})$.
With two players, even with equal budgets, these quantities can decay as slowly as $t^{-1/2}$ and $t^{-3}$, respectively.
\Cref{prop:rates:fields} gives sharp rates in both parts of the theorem.

The theorem does not extend to player-specific scores.
With the scores $f_{ij}(x) = \beta_i x$, the change of variables $z_{ij} = \beta_i x_{ij}$ turns a game with equal budgets into a game without scores in which the budgets are proportional to $\beta_i$.
Thus the three-player example of \cref{thm:cycle:blotto} gives an attracting periodic orbit with equal budgets and player-specific scores.

To see why the two largest budgets matter, suppose that a player's opponents move some of their spending from the second battlefield to the first.
The derivative of her marginal utility $v s / (s + x)^2$ with respect to the opponents' expenditure $s$ has the sign of $x - s$.
Suppose that she accounts for at most half of the spending on each battlefield.
Then, to first order, the move does not increase her marginal utility on the first battlefield and does not decrease it on the second.
Hence her optimal expenditure on the first battlefield does not increase.
At an equilibrium, a player's best response can therefore have a positive slope only if she spends more than all her opponents together on one of the battlefields.
There are at most two such players, one for each battlefield.
Under condition~\eqref{eq:fields:budget}, the product of the slopes of their best responses is at most $1 / 2$, so a change by one of them is damped once both have responded.
This gives uniqueness and local stability, even when some players are indifferent about starting to spend on a battlefield.

For global convergence, we have to control the slopes away from equilibrium.
The two conditions in \eqref{eq:slopes} need not hold for all values of the opponents' expenditure, whichever battlefield we use to describe the actions.
We therefore modify the Lyapunov function from the proof of \cref{thm:inv}.
There we integrated the displacement toward a best response along a line in the logarithms of the total and the share.
In terms of the total $S$ and the action $x_i$, this line is a parabola $x_i = q_i S^2$, whose slope is $2 x_i / S$, i.e., twice the player's share.
Here we vary the slope so that when most of the spending is on one battlefield, we use the player's share of the spending on the other one.
In between, we use a weighted average of the two shares.
Since the weights are the same for every player, these averages sum to one over the players, and we can complete squares as in \eqref{eq:squares}.
\Cref{app:thm:equal:proof} gives the construction, which uses a polynomial inequality that we verify by computer.

\subsubsection{Similar Relative Values}\label{sec:budget:proportional}

We call the values \emph{proportional} if $v_{ij} = w_i v_j$ for some $w_i, v_j > 0$.
In this case, the players agree on the relative values of the battlefields, but they may have different budgets.
We first study proportional values and then ask how much disagreement we can allow.

\paragraph{Proportional values and equal speeds.}
If we divide player $i$'s utility by $w_i$, the utilities sum to $\sum_j v_j$, since the winning probabilities on each battlefield sum to one.
Moreover, given her own action, each rescaled utility is convex in the other players' expenditures wherever they spend on every battlefield.
Indeed, a player's winning probability on a battlefield is a nonincreasing convex function of the sum of the other players' scores there, and this sum is concave in their expenditures.
Thus the game is socially concave, except that the utilities are discontinuous where a battlefield receives no spending.

\begin{corollary}\label[corollary]{cor:common}
Consider Lottery Blotto with proportional values and general scores $f_{ij}$.
If the speeds are equal or there are two players, the expenditures converge to the unique Nash equilibrium.
The distance to this equilibrium is $O(e^{-\amin t / 2})$.
For weights $\lambda_i = 1 / w_i$, the Nash gap satisfies
\[
    G_\lambda(x(t)) \le \frac{\amax}{\amin} e^{-\amin t} G_\lambda(x(0)) \qquad (t \ge 0).
\]
\end{corollary}

By \cref{lem:blotto:limits}, the Nash gap is continuous at every limit point, so its decay implies that every limit point is an equilibrium.
\Cref{app:cor:common:proof} gives the details.

\paragraph{Proportional values and player-specific speeds.}
We next allow different speeds for more than two players.
Dividing each player's utility by a constant, we can assume that all players have the same values $(v_j)_j$ with $\sum_j v_j = 1$.
At equilibrium, every player then spends a fraction $v_j$ of her budget on battlefield $j$.

\begin{theorem}\label{thm:balanced}
In Lottery Blotto with proportional values and equal budgets, for any number of players and battlefields and all positive speeds, the expenditures converge to the unique Nash equilibrium.
More generally, this holds if either
\[
    \min_i B_i \ge \frac{19}{20} \max_i B_i
    \qquad\text{or}\qquad
    \frac{1}{14} \le B_i \le \frac{1 + \sqrt{11 / 27}}{2} \quad\text{for all } i .
\]
Both the distance to the equilibrium and the Nash gap decay exponentially.
\end{theorem}

We do not know whether the dynamics converge for all positive budgets and speeds.

If we measure the expenditures on each battlefield $j$ in units of $v_j$, player $i$ spends the same amount $B_i$ on every battlefield at equilibrium.
If her opponents spend $s$ in these units on some battlefield, then by \eqref{eq:blotto:response} her optimal expenditure there is $(c_i \sqrt s - s)_+$, with the same $c_i$ for all battlefields.

Under the second condition on the budgets, we show that a weighted sum of squared distances to the equilibrium decreases.
If the first condition holds and $\max_i B_i \ge 10 / 133$, the second holds as well, since then $\min_i B_i \ge 1 / 14$ and no player has more than $20 / 39$ of the total budget.

For the remaining case, we compare the expenditures on two battlefields, as we did for two parallel links in \cref{sec:budget:route}.
Among all ordered pairs of battlefields, we choose one that maximizes the sum of the positive differences between the players' expenditures per unit of value.
Suppose that a player's opponents spend $s$ on one of the two battlefields and $s' \ne s$ on the other in these units.
The difference quotient of $c_i \sqrt s - s$ between these two values is $c_i / (\sqrt s + \sqrt{s'}) - 1$.
Thus it is nonpositive if $\sqrt s + \sqrt{s'} \ge c_i$, which requires a lower bound only on the sum of the two square roots.
On the limit set, we show that this inequality holds for every player if the two battlefields are a maximizing pair.
The difference quotient of the optimal expenditure is then also nonpositive.
Moreover, it is at least $-1/2$, because wherever the optimal expenditure is positive we have $\sqrt s < c_i$ and hence $c_i / (2 \sqrt s) - 1 > -1/2$.

Let $Z$ be the difference between the total expenditures per unit of value on the two battlefields.
We have $Z \ge 0$, since otherwise reversing the pair would increase the sum of the positive differences.
For a player whose own expenditures differ by $z \ge 0$, the expenditures of her opponents differ by $Z - z \ge -z$, so her optimal expenditures differ by at most $z / 2$.
The maximal sum of positive differences therefore decreases exponentially along every trajectory in the limit set.
Since these trajectories are bounded and defined for all past times, it vanishes on the limit set.
\Cref{app:balanced} gives both arguments, and \cref{app:rates:balanced} gives sharp rates.

\paragraph{Nearly proportional values.}
Can small disagreements about the relative values prevent convergence?
In the proof for equal speeds, we use that the rescaled utilities have a constant sum, and a small change in the values can destroy this property.
For a given game, one can expect convergence to survive if the change is small enough.
However, the size of the change that we can allow might depend on the numbers of players and battlefields, on the budgets, and on the values.
The following theorem gives a bound that works for all games.

\begin{theorem}\label{thm:values}
There are absolute constants $\epsilon, c, C > 0$ with the following property.
In Lottery Blotto, suppose there are positive numbers $w_i, v_j$ such that
\[
    1 - \epsilon \le \frac{v_{ij}}{w_i v_j} \le 1 + \epsilon
    \qquad\text{for every } i, j .
\]
Then for all positive budgets there is a unique Nash equilibrium, and the following statements hold.
\begin{enumerate}[label=(\roman*)]
\item If $\amax / \amin \le 1 + \epsilon$, the expenditures converge to the equilibrium.
Normalize each player's values to sum to one, and let $G$ be the sum of the gains from unilateral deviations in these units.
Then
\begin{equation}\label{eq:values:13}
    G(x(t)) \le C e^{-c \amin t} G(x(0)).
\end{equation}
\item With two players, the expenditures converge to the equilibrium for all positive speeds.
\end{enumerate}
For all positive speeds the equilibrium is locally attracting.
Whenever the expenditures converge to it, the distance to it is $O(e^{-\amin t / 2})$ and the Nash gap is $O(e^{-\amin t})$ (\cref{prop:rates:values}).
\end{theorem}

The theorem applies even if one player has almost the entire budget or if a battlefield has an arbitrarily small value for all players.
For proportional values, it guarantees convergence in every game for all speed ratios up to $1 + \epsilon$.
In contrast, for socially concave games in general, any departure from equal speeds can prevent convergence when there are at least three players (\cref{thm:social}).

One difficulty is that when many players each win a battlefield with a small probability, the effects of small changes in their values can add up.
We therefore change the players' utilities without changing their best responses.
As we explained at the end of \cref{sec:future}, we can apply the same increasing function to all marginal utilities of a player.
The logarithm turns a multiplicative change in a value into an additive constant, which cancels when we compare the marginal utilities of the same player on the same battlefield at two profiles.
If we normalize the values suitably, the equilibrium marginal utilities of players with small budgets are close to one.
We choose a function that equals the logarithm up to a constant near one and equals the identity away from one.
It changes all marginal utilities only slightly, so we can still use the argument for proportional values.
Integrating the transformed marginal utilities gives a new game with the same best responses.
We bound its Nash gap and compare it with the original one.
\Cref{app:values} gives the proof, including a separate argument for a player who holds almost the entire budget.

\paragraph{Two players with equal budgets.}
We now allow more disagreement for two players.
We measure it by the number $\Gamma$ from \cref{sec:budget:ces}, which for two players is
\[
    \Gamma = \max_{j, k} \frac{v_{1j} / v_{1k}}{v_{2j} / v_{2k}}
           = \frac{\max_j v_{1j} / v_{2j}}{\min_j v_{1j} / v_{2j}} .
\]
Proportional values correspond to $\Gamma = 1$.
Canann~\cite{canann2026algebraic} shows that multiple equilibria require $\Gamma \ge 17 + 12 \sqrt 2$.
Even when the equilibrium is unique, however, convergence is a separate question.

\begin{theorem}\label{thm:disagreement}
Consider Lottery Blotto with two players who have equal budgets, and suppose that $\Gamma \le 2$.
Then for any number of battlefields and all positive speeds, the expenditures converge to the unique Nash equilibrium.
Both the distance to the equilibrium and the Nash gap decay exponentially.
\end{theorem}

We do not know the largest $\Gamma$ that guarantees convergence.

To see why equal budgets help, normalize each player's values to sum to one.
Each player can then secure the utility $1/2$ by copying the expenditures of the other player.
We consider how much each player's maximum utility exceeds $1/2$, divide this excess by the speed of the \emph{other} player as in the proof for two players in \cref{sec:gap:social}, and add the two terms.
Let $\Omega$ be the union of the set of limit points of the trajectory and the set of Nash equilibria.
By \cref{lem:blotto:limits}, this set is compact and both players spend on every battlefield at each of its points.
Hence the sum of the two terms is continuous on $\Omega$ and has a maximum there.

Through every point of $\Omega$ passes a trajectory that stays in $\Omega$ for all past and future times.
At a maximizing point, the derivative of the sum along this trajectory therefore vanishes.
We use $\Gamma \le 2$ to show that at this point the players' maximum utilities add up to less than $1.06$.
Suppose that $a_1 \ge a_2$.
Then the first player's term has at least as much weight as the second player's term, so the first player's maximum utility is less than $0.56$ on all of $\Omega$.
This in turn bounds the Lagrange multiplier of her budget constraint, and her expenditures then give a bound on the second player's multiplier.
In \cref{app:thm:disagreement:proof} we use these bounds, together with numerical estimates that we verify by computer, to show that the distance between any two trajectories in $\Omega$ decreases exponentially.
Since the trajectories in $\Omega$ extend infinitely far into the past, $\Omega$ consists of a single point.
\Cref{prop:rates:disagreement} gives the sharp exponents for the distance to the equilibrium and the Nash gap as functions of $\Gamma$ and $\amin$.

\subsubsection{Small Budgets}\label{sec:gap:small}

If each player has a sufficiently small fraction of the total budget, we can allow arbitrary positive values.
Let $\Delta = \max_i B_i$ be the largest budget, and let $\Lambda = \max_{i, j, k} v_{ij} / v_{ik}$ be the largest ratio between a player's values for two battlefields.

\begin{theorem}\label{thm:small}
In Lottery Blotto, suppose that
\[
    \Delta \le \frac{1}{64 m \Lambda} \left(\frac{\amin}{\amax}\right)^2 .
\]
Then the expenditures converge to the unique Nash equilibrium.
The distance to the equilibrium is $O(e^{-\amin t / 2})$, and the Nash gap is $O(e^{-\amin t})$.

When the speeds are equal, the dependence on $m$ and $\Lambda$ is sharp up to a constant factor.
For every $m \ge 3$ and $\Lambda \ge 80$, there is a number $n$ of players with the following property.
For any prescribed positive speeds of these $n$ players, there is a game with $m$ battlefields, largest ratio $\Lambda$ between a player's values, and $\Delta \le 80 / (m \Lambda)$ that has a unique Nash equilibrium and an attracting periodic orbit.
The orbit attracts an open set of initial profiles in which all expenditures are positive.
For $m \ge 4$, the players can have equal budgets.
\end{theorem}

For example, when the speeds and budgets are equal, $n \ge 64 m \Lambda$ players suffice for convergence.
More generally, suppose that we replace each player by $k$ players with the same values and speed who divide her budget equally.
This divides $\Delta$ by $k$ and changes neither the speeds nor $\Lambda$, so the condition holds for all sufficiently large $k$.
Feldman, Lai, and Zhang~\cite{feldman2009proportional} study such games with many small players in the context of resource allocation.

If the number of battlefields grows with the number of players, convergence can still fail.
In the examples that show sharpness in \cref{thm:small} for $m \ge 4$, only two players spend on the first three battlefields along the periodic orbit.
Each additional battlefield allows us to add more players without changing how these two players divide their budgets, even though every player values every battlefield (\cref{sec:failure:blotto}).
With only two battlefields, the situation is different.
By \cref{thm:equal}, it then suffices for all values and speeds that no player has more than one-third of the total budget.

To prove convergence, we take logarithms of the marginal utilities, which does not change the best responses.
If the opponents spend $s > 0$ on a battlefield that a player values at $v$, the logarithm of her marginal utility at the expenditure $z$ is
\[
    \log v + \log s - 2 \log(s + z) .
\]
Again, the value cancels when we compare two profiles.
Integrating with respect to $z$ gives a game with the same best responses, and we consider the Nash gap of this game, with weights $a_i$.

Small budgets help for the following reason.
If $S_j$ is the total expenditure on battlefield $j$, each player accounts for at most a fraction $\Delta / S_j$ of it.
Initially, even a player with a small budget may account for most of the spending on a battlefield if the other players spend very little there.
We show in \cref{app:thm:small:proof} that eventually, on every battlefield,
\[
    S_j \ge \frac{1}{14 m \Lambda} \cdot \frac{\amin}{\amax},
    \qquad
    p_{ij} \le \frac{\Delta}{S_j} \le \frac{7}{32} \cdot \frac{\amin}{\amax} .
\]
Thus even if a player moves her whole budget to one battlefield, she changes the total expenditure there only by a small fraction.
Once these bounds hold, the derivative of the Nash gap of the new game is strictly negative unless the expenditures are already at equilibrium.

\paragraph{A bound that does not depend on the speeds.}\label{sec:future:small}
The bound in \cref{thm:small} tends to zero as the ratio of the fastest speed to the slowest grows.
We now give a bound that is independent of the speeds.

\begin{theorem}\label{thm:future:small}
For every $\Lambda > 1$ there is a constant $c_\Lambda > 0$ with the following property.
In Lottery Blotto with $m$ battlefields, suppose that $v_{ij} / v_{ik} \le \Lambda$ for every player $i$ and all battlefields $j$ and $k$, and that
\[
    \Delta \le c_\Lambda m^{-\Lambda} .
\]
Then for all positive speeds the expenditures converge to the unique Nash equilibrium.
The distance to the equilibrium is $O(e^{-\amin t / 2})$, and the Nash gap is $O(e^{-\amin t})$.
\end{theorem}

For example, if all values lie between one and two, a constant times $m^2$ players with equal budgets suffice, no matter how different their speeds are.
If the speeds are comparable, \cref{thm:small} is better for many battlefields, since its bound decreases only as $1 / m$.
We do not know the optimal dependence on $m$ for a bound that works for all positive speeds.

The proof has two parts.
In the first part, we bound the spending on each battlefield from below.
The idea is that a battlefield on which little is spent must be attractive to players who spend much more elsewhere.
For each $k$, consider the smallest amount that all players except one spend together on a group of $k$ battlefields, where we minimize over the group, the excluded player, and the profile in the limit set.
Take a trajectory through a minimizing profile that stays in the limit set for all past and future times.
At this profile, the derivative of the remaining players' spending on the group is zero.
Thus either some remaining player is reducing her spending on the group or none of them is changing it.
If the remaining players do not spend their whole budgets on the group, in either case one of them, say player $i$, has a best response with a positive expenditure on some battlefield outside the group.

We claim that player $i$'s opponents cannot spend much on this outside battlefield.
Since she spends on it at her best response, her marginal utility there is at least as high as on every battlefield in the group.
We compare it with the battlefield in the group on which her opponents spend the least.
On this battlefield, they spend at most a fraction $1 / k$ of the total spending on the group, and she spends at most $\Delta$.
Suppose that they spend at least $\Delta$ on it.
In \cref{app:thm:future:small:proof}, we show that this is always the case if $c_\Lambda$ is sufficiently small, by first comparing the outside battlefield with several battlefields of the group at once.
Since the ratio of player $i$'s values is at most $\Lambda$, it follows that on the outside battlefield her opponents spend at most $\Lambda / k$ times the total spending on the group, up to an error of order $\Delta$.

We now add the outside battlefield to the group and exclude the original player again.
Thus from $k$ to $k + 1$ battlefields, the minimum increases at most by a factor of $1 + \Lambda / k$, up to an error of order $\Delta$.
The product of these factors for $k = 1, \ldots, j$ is of order $j^\Lambda$.
If we divide by these products, the errors are summable because $\Lambda > 1$.
All players but one spend at least $1 - \Delta$ on all battlefields together, and working backward from there gives a lower bound of order $m^{-\Lambda}$ for a single battlefield.
This is where the bound on $\Delta$ in the theorem comes from.

In the second part, we take logarithms of the marginal utilities as in the proof of \cref{thm:small}.
This time, we compare the best responses with future expenditures using \cref{lem:future}.
The lower bound on spending ensures that each player has only a small effect on the total expenditures, and this comparison then rules out persistent changes in the expenditures.

\subsubsection{Winning Probabilities at Equilibrium}\label{sec:further:shares}

We can check the conditions above without computing an equilibrium.
Suppose instead that we know one Nash equilibrium, and let $q_{ij}$ be the probability that player $i$ wins battlefield $j$ at this equilibrium.
How small do these probabilities have to be for the equilibrium to be unique, and how small for it to be locally attracting?
The two answers are close, but different.
For the second question, we call the equilibrium \emph{strictly complementary} if, whenever a player spends nothing on a battlefield, her marginal utility of spending there is strictly smaller than on the battlefields on which she spends.

\begin{theorem}\label{thm:shares}
In Lottery Blotto, there are two sharp constants
\[
    0.829850 \le c_{\rm dyn} < 0.829851, \qquad
    0.832376 \le c_{\rm stat} < 0.832377
\]
with the following properties.
\begin{enumerate}[label=(\roman*)]
\item If $q_{ij} \le c_{\rm stat}$ for every $i, j$, the given equilibrium is unique.
For every larger bound, there is a game with two distinct equilibria both satisfying the bound.
\item If $q_{ij} \le c_{\rm dyn}$ for every $i, j$ and the equilibrium is strictly complementary, it is locally exponentially attracting for all positive speeds.
For every larger bound, there is a game with a unique, strictly complementary equilibrium satisfying the bound and a choice of speeds for which the trajectories from almost every initial profile with positive expenditures do not converge.
\end{enumerate}
Even without strict complementarity, the equilibrium is locally exponentially attracting for all positive speeds if $q_{ij} \le (1 + \sqrt{3 / 7}) / 2$ for every $i, j$.
\end{theorem}

For example, if no player wins a battlefield with probability more than $83\%$ at the given equilibrium, this equilibrium is unique.
However, it need not be locally attracting, even if it is strictly complementary.
These results do not require any restriction on the budgets, the number of battlefields, or the disagreement about their values.

In the proof, we compare the changes in the Lagrange multipliers of the players' budget constraints with the changes in the total spending on each battlefield.
For uniqueness, we compare two equilibria.
For local attraction, we ask whether the linearization can have an eigenvalue on the imaginary axis.
Both arguments reduce to an inequality on a single battlefield.
When the linearized system oscillates, the changes in the multipliers of different players can peak at different times.
These differences in timing depend on the speeds and lead to a stricter condition.
Whenever one of the inequalities fails, we construct a game that violates the corresponding guarantee.
\Cref{app:shares} gives the two inequalities and proves sharpness, and we verify the decimal bounds on the constants by computer.

\subsection{Cournot Competition}\label{sec:inv:market}

In Cournot competition, firms that produce a homogeneous good simultaneously choose how much to produce.
If a firm increases its output, the market price falls, and the firm receives the new price on \emph{all} the units it sells.
A best response takes this effect into account.

\paragraph{One market.}
Let $x_i \ge 0$ be firm $i$'s output and $S = \sum_i x_i$ the total output.
Suppose that the market price is $P(S) = A S^{-\nu}$ for $S > 0$, where $A, \nu > 0$.
The price elasticity of demand is then the constant $-1 / \nu$.
Firm $i$'s profit is
\[
    u_i(x) = x_i P(S) - c_i(x_i),
\]
where the production cost $c_i$ is strictly increasing, convex, and twice continuously differentiable with $c_i(0) = 0$.
If $\nu < 1$, the revenue $x_i P(S)$ tends to zero as $S$ tends to zero, so we define it to be zero at $S = 0$.
If $\nu \ge 1$, we assume that initially at least two firms produce positive quantities.
For $\nu = 1$ and $S > 0$, the revenue is $A x_i / S$, so the firms face the same incentives as contestants who compete for a prize of value $A$.

If $0 < \nu \le 1$ and the other firms' total output is positive, the profit is concave in the firm's own output.
For $\nu > 1$, the profit need not be concave.
We show below, however, that the firm's best response still maximizes a strictly concave function, so our analysis also covers this case.

For identical positive constant marginal costs, Corch\'on and Torregrosa~\cite[condition (2)]{corchon2020cournot} show that an equilibrium with positive total output exists if and only if $n > \nu$, and it is then unique.
Snyder, Van Gorder, and Vajravelu~\cite[Sections~2--3]{snyder2013continuous} study the case $P(S) = 1 / S$ with constant marginal costs.
Their adjustment equation agrees with equation~\eqref{eq:br} with unit speeds whenever all best responses are positive.

\begin{theorem}\label{thm:cournot}
Let the speeds be arbitrary and positive.
If $n > \nu$, the outputs converge to the unique Nash equilibrium with positive total output.
If $n \le \nu$, there is no such equilibrium, and all outputs tend to zero.
If $n = \nu$, the market shares converge to $1 / n$ and the Nash gap is $O(t^{-1 - 1 / n})$.
If $n < \nu$, the market shares converge to limits in which a firm that adjusts more slowly has a strictly larger share.
In this case the outputs decay exponentially, but the Nash gap tends to infinity.
\end{theorem}

The condition $n > \nu$ is necessary for an equilibrium with positive output for the following reason.
The marginal profit of firm $i$ is $P(S) (1 - \nu p_i) - c_i'(x_i)$, where $p_i = x_i / S$ is its market share.
At an equilibrium, every firm with positive output has zero marginal profit, so $\nu p_i < 1$.
Summing over these firms gives $\nu < n$.

If $n < \nu$, each firm retains a positive share even as the total output vanishes, and the limiting shares depend only on $\nu$ and the speeds.
The reason is that at low output, the marginal cost becomes negligible compared with the price, so the firms' incentives depend only on their shares.
Although all outputs tend to zero both for $n = \nu$ and for $n < \nu$, the gains from deviating vanish in the first case and grow without bound in the second.

To prove convergence for $n > \nu$, we divide the marginal profit by the price.
The result,
\[
    1 - \nu p_i - \frac{c_i'(S p_i)}{P(S)} ,
\]
is strictly decreasing in $p_i$ and, for $p_i > 0$, also in $S$.
This gives the two conditions in \eqref{eq:slopes}.
To see this, suppose that the total output $s$ of the other firms increases and that firm $i$'s best responses before and after are both positive.
If its optimal share did not decrease, the total output would increase, and the normalized marginal profit at the new best response would be negative.
If the total output at its best response decreased, its share would decrease as well, and the normalized marginal profit would be positive.
Both contradict the first-order condition.
Once $P(s) \le c_i'(0)$, the best response is zero.
The optimal share is then zero as well, and the total output is $s$.
Since the best response is continuous at this threshold, the optimal share is nonincreasing in $s$, which is the second condition, and $s + b_i(s)$ is nondecreasing, which is the first.
If $n > \nu$, the total output also stays bounded away from zero, as \cref{thm:inv} requires, because at low output the firms' best responses sum to more than $S$, so $\sum_i x_i / a_i$ increases.

The same normalization handles the case $\nu > 1$, in which the profit need not be concave.
If the other firms produce a positive total output, the normalized marginal profit is strictly decreasing in the firm's own output.
Integrating it gives a strictly concave function with the same maximizer as the profit.
Thus \cref{thm:inv} applies to the dynamics, which are the same for the original profits and for these concave functions.
If $n \le \nu$, the total output tends to zero, and we need a separate argument (\cref{app:thm:cournot:proof}).

For $n > \nu$, \cref{prop:rates:cournot} gives sharp rates for the distance to the equilibrium and the Nash gap.
There we assume that the costs are three times continuously differentiable near positive equilibrium outputs and that the marginal cost at zero of each firm that produces nothing at the equilibrium strictly exceeds the equilibrium price.
If $\nu \ge 2$ is an integer, both quantities decay exponentially in each such game, but no positive exponent holds uniformly over all costs and all speeds with a given $\amin$.

\paragraph{Several markets.}
Now suppose that the firms sell in several markets.
Firm $i$ sells the quantity $x_{ie} \ge 0$ in market $e$, and the price in this market is
\[
    A - \big(c_e (S_e + B_e)\big)^d ,
\]
where $S_e = \sum_i x_{ie}$ is the total quantity sold by the firms, $B_e \ge 0$ is a given background quantity, $c_e > 0$, and $d \ge 1$.
The intercept $A$ and the exponent $d$ are the same in all markets.
The cost of each firm is a continuous convex function of its total output.
The firms can have access to different sets of markets, and they can have capacities in individual markets as well as a bound on their total output.
We assume that each firm's feasible set, given by these constraints and nonnegativity, is nonempty and compact.

\begin{theorem}\label{thm:future:markets}
Consider Cournot competition in several markets with the prices, costs, and constraints described above.
For all positive speeds, every trajectory converges to the unique Nash equilibrium.
Both the distance to the equilibrium and the Nash gap decay exponentially.
\end{theorem}

We prove this theorem together with \cref{thm:future:power} for parallel links in \cref{app:thm:future:power:proof}.
Let $b$ be the quantity that a firm sells in market $e$, and let $T$ be the total quantity in this market, including $b$ and $B_e$.
The firm's marginal revenue in market $e$ is $A - c_e^d T^{d - 1} (T + d b)$.
For parallel links, we took the $d$th root of $c_e^d T^{d - 1} (T + d b)$ and obtained $c_e F(T, b)$, with the function $F$ in \eqref{eq:future:root}.
Here the firm also chooses its total output, so we have to transform its marginal production cost in the same way.
At its best response, the firm compares $c_e^d T^{d - 1} (T + d b)$ in each market with $A - c$, where $c$ is a subgradient of its production cost at its total output.
Let $H$ be the increasing function that takes the $d$th root of a nonnegative number and leaves negative numbers unchanged.
Applying $H$ to both sides of this comparison does not change the best responses.
The new marginal cost in market $e$ is $c_e F(T, b) - H(A - c)$.
Since $c$ is nondecreasing in the firm's total output, so is $-H(A - c)$.
Its integral is therefore a convex function of the total output, even if the original production cost is not smooth.

If the marginal production costs are constant, the results on congestion games in \cref{sec:gap:traffic} apply to other inverse demand functions.
Suppose that the price in market $e$ is $A_e - \ell_e(S_e)$ and that firm $i$ has the constant marginal cost $c_i$.
The negative of the firm's profit from selling $x_{ie}$ units in this market is $x_{ie} [\ell_e(S_e) + c_i - A_e]$.
This is the cost of a user who sends the load $x_{ie}$ over a resource with the delay function $\ell_e$ and the toll $t_{ie} = c_i - A_e$.
Hence \cref{thm:loads,thm:future:loads} apply if the functions $\ell_e$ are polynomials as in these theorems and each firm chooses its outputs from a compact convex set, for example because of capacities.

\subsection{Charitable Giving}\label{sec:budget:gifts}

Consider $n$ donors and $m$ projects.
Donor $i$ divides a budget $B_i > 0$ among a nonempty set $J_i$ of eligible projects, and each project is eligible for at least one donor.
For example, the projects could be public services in different neighborhoods, and a donor may want to support only the services in her own neighborhood.
Let $x_{ij} \ge 0$ be her gift to project $j$, with $x_{ij} = 0$ for $j \notin J_i$ and $\sum_j x_{ij} = B_i$.
The total funding of project $j$ is $S_j = \sum_i x_{ij}$.
In Trading Post, a buyer benefits only from her own share of each good.
Here, in contrast, every donor benefits from the full amount raised for each of her projects.

We first consider utilities of the form
\begin{equation}\label{eq:gifts}
    u_i(x) = \sum_{j \in J_i} V_{ij}(S_j)
\end{equation}
with increasing, strictly concave benefits $V_{ij}$.
These include CES preferences with $V_{ij}(S) = v_{ij} f_{\alpha_i}(S)$ as in \eqref{eq:ces} for $\alpha_i > 0$.
We also consider donors who want their projects funded in fixed proportions $d_{ij} > 0$.
Following Brandt, Greger, Segal-Halevi, and Suksompong~\cite{brandt2025coordinating}, their utility is $\min_{j \in J_i} S_j / d_{ij}$.
In both cases, a donor chooses how to divide a fixed amount, taking the other donors' gifts as given.

\paragraph{Donors with the same ideal funding.}
Suppose first that every donor can give to every project and that each donor would choose the same totals $S^*$ if she could allocate all donors' budgets alone.
We call $S^*$ the \emph{ideal funding} of the donors.
They can still have very different preferences over other allocations.
The following proposition shows how quickly the total funding approaches $S^*$ and that the individual gifts converge as well.

\begin{proposition}\label[proposition]{prop:gifts}
Suppose every donor can give to every project, the benefits in \eqref{eq:gifts} are continuously differentiable, and all donors have the same ideal funding $S^*$ with every $S_j^* > 0$.
Then for all positive speeds,
\[
    \|S(t) - S^*\|_1 \le e^{-\amin t} \|S(0) - S^*\|_1 .
\]
Each donor's gifts converge to a limit $x_i^*$, with
$\|x_i(t) - x_i^*\|_1 \le (a_i / \amin) e^{-\amin t} \|S(0) - S^*\|_1$.
Every division of gifts giving totals $S^*$ is a Nash equilibrium.
The Nash gap is $O(e^{-\amin t})$.
\end{proposition}

\begin{proof}
Let $D = \|S - S^*\|_1 / 2$, and let $A$ be the set of overfunded projects, i.e., those with $S_j > S_j^*$.
Since $S$ and $S^*$ have the same sum, $D = \sum_{j \in A} (S_j - S_j^*)$.
Let $\Delta_i = b_i - x_i$ be the change if donor $i$ alone switches to her best response.
We first show that this change reduces the excess funding of the overfunded projects.

At her best response, donor $i$'s marginal benefit is the same on all projects to which she gives and no larger on the others.
At $S^*$, her marginal benefits are the same on all projects.
We compare the two common values.
If the value at her best response is not larger, then $S_j + \Delta_{ij} \ge S_j^*$ for every project $j$.
Since both sides have the same sum over the projects, equality holds for every project.
If the value at her best response is larger, then $S_j + \Delta_{ij} < S_j^*$ for every project to which she gives a positive amount at her best response.
In both cases, she reduces her gift to each overfunded project by at least $\min\{x_{ij}, S_j - S_j^*\}$, and she increases her gift to any other project by at most $S_j^* - S_j$.

If we add these reductions over all donors, they cover the excess $S_j - S_j^*$ on each overfunded project.
Hence $\dot D \le -\amin D$ almost everywhere, which proves the first bound.
Moreover, the increases in each donor's gifts sum to at most $D$, so $\|\Delta_i\|_1 \le 2 D$.
Integrating $\|\dot x_i\|_1 \le 2 a_i D$ from $t$ to infinity gives the bounds on the individual gifts.

If the totals are $S^*$, every donor attains the maximum of her utility over all divisions of the total budget, so the profile is a Nash equilibrium.
For the same reason, donor $i$'s gain from deviating at time $t$ is at most the difference between her utilities at $S^*$ and at $S(t)$.
This difference is $O(e^{-\amin t})$ because the benefits are continuously differentiable.
\end{proof}

\paragraph{Donors who disagree.}
We next allow the donors to disagree and to have different sets of eligible projects.
In part~(i) of the following theorem, we assume bounds on how fast the marginal benefits decrease.
In part~(ii), we allow CES preferences, whose marginal benefits are unbounded near zero, and donors who want to fund projects in fixed proportions.

\begin{theorem}\label{thm:gifts}
In the charitable giving game, the following statements hold for all positive speeds.
\begin{enumerate}[label=(\roman*)]
 \item Suppose the benefits in \eqref{eq:gifts} are twice continuously differentiable, with $0 < h \le -V_{ij}'' \le H$ on the feasible ranges.
 All Nash equilibria have the same totals $S^*$.
 From any initial profile sufficiently close to the set of Nash equilibria, the gifts converge exponentially to a single equilibrium.
 This holds from every initial profile if any of the following conditions is satisfied.
 \begin{itemize}
   \item For each donor $i$, the marginal benefits $V_{ij}'(S_j^*)$ are equal over $j \in J_i$.
   \item The bipartite graph with edges $(i, j)$ for $j \in J_i$ is a forest.
   \item There are at most two donors or at most two projects.
 \end{itemize}
 \item Suppose each donor has either CES preferences with $\alpha_i > 0$ or preferences for funding in fixed proportions.
 Then from every initial profile the gifts converge exponentially to a single Nash equilibrium, and the equilibrium totals are unique.
\end{enumerate}
In each convergence result, both the distance to the limit and the Nash gap decay exponentially.
\end{theorem}

For general quadratic benefits, the local guarantee in part~(i) can coexist with an attracting periodic orbit (\cref{thm:cycle:gifts}).
The totals are unique in part~(i) even if each $V_{ij}$ is only continuously differentiable and strictly concave, since the comparison of two equilibria in \cref{app:gifts} uses only that each marginal benefit $V_{ij}'$ is strictly decreasing.

The first condition in part~(i) extends the assumption of \cref{prop:gifts} to donors with different sets of projects: at the totals $S^*$, each donor's marginal benefits are the same on all her projects.
In the proof, we consider a group of projects whose excess funding is large compared with that of every project outside the group.
A donor who can move money out of this group has an incentive to do so.
Among all groups, we choose one that maximizes the total excess funding divided by a factor that depends on the size of the group, and we show that this maximum decreases.
We can use the same argument near an equilibrium.
There, a donor's best response gives nothing to a project whose marginal benefit at the totals $S^*$ is strictly below the largest one among her projects.
Her gift to such a project therefore satisfies $\dot x_{ij} = -a_i x_{ij}$ and decays exponentially.

For part~(ii), let $s_{ij} = S_j - x_{ij}$, and for CES preferences let $d_{ij} = v_{ij}^{1 / \alpha_i}$.
The best response then has the same form for both kinds of preferences,
\begin{equation}\label{eq:gifts:level}
    b_{ij} = (d_{ij} t_i - s_{ij})_+, \qquad
    \sum_{j \in J_i} (d_{ij} t_i - s_{ij})_+ = B_i .
\end{equation}
In other words, starting from the other donors' gifts, she raises the lowest ratios $s_{ij} / d_{ij}$ to a common level $t_i$.
For fixed proportions, $t_i$ is the utility that she attains.
For CES preferences, $t_i^{-\alpha_i}$ is the common marginal benefit on the projects to which she gives.
Brandt, Greger, Segal-Halevi, and Suksompong~\cite[Propositions~8 and~9 and Remark~1]{brandt2025coordinating} discuss related cases in which different preferences have the same best responses.

We use the negative of their potential function~\cite[equation~(5)]{brandt2025coordinating}.
This function is convex, and each donor's best response minimizes it over her own gifts.
Hence each donor's adjustment decreases the function unless she already plays her best response.
This proves convergence to the set of Nash equilibria, even when all donors adjust simultaneously at different speeds.

To obtain convergence to a single equilibrium, we apply part~(i).
This is possible because quadratic benefits with marginal benefits $C_i - S_j / d_{ij}$, for sufficiently large $C_i$, give exactly the same best responses.
Since every project receives positive total funding at equilibrium, the original utilities are Lipschitz continuous near the equilibrium totals.
Thus the Nash gap also decays exponentially.
\Cref{app:gifts} gives the proofs.

\section{Non-Convergence of Best-Response Dynamics}\label{sec:failure}

We now construct games in which the dynamics do not converge.
If the only Nash equilibrium is unstable and satisfies the conditions that we state at the beginning of \cref{sec:failure:hopf}, the trajectories from almost every initial profile do not converge.
However, this alone does not show that they approach a periodic orbit.
Conversely, if the equilibrium is locally attracting, there can still be an attracting periodic orbit farther away.
We construct attracting periodic orbits in both cases.

We group the constructions by method.
In \cref{sec:failure:hopf}, the equilibrium is unstable, and we obtain attracting periodic orbits close to it from Hopf bifurcations.
In \cref{sec:failure:family}, we start from dynamics with a whole family of periodic orbits and perturb the game such that one of these orbits persists and attracts nearby trajectories.
In \cref{sec:failure:return}, we follow the trajectories around a cycle and analyze the resulting return map directly.
In \cref{sec:failure:prescribed}, we first choose a periodic trajectory and then find utilities for which the dynamics follow it.
The last three methods do not need an unstable equilibrium.
In particular, we use the second one for strongly monotone games with smooth utilities, whose equilibrium is always locally attracting.

In many of these constructions, we first decide toward which actions the players should move at each time, and we then choose utilities for which these actions are best responses.
In each case, we check that these actions maximize the players' utilities over their whole action sets, at every profile that the argument uses.
Further examples of non-convergence are part of the proofs of \cref{thm:order,thm:aggregate,thm:influence,thm:public,thm:conflict,cor:graph,thm:additive,thm:loads,thm:shares}.

\subsection{Unstable Equilibria and Hopf Bifurcations}\label{sec:failure:hopf}

Consider a game with a unique Nash equilibrium, and suppose that the best responses are locally Lipschitz continuous and that they are smooth near the equilibrium.
If a trajectory converges, its limit must then be the equilibrium.
Suppose that the linearization of the dynamics at the equilibrium has an eigenvalue with positive real part and that no eigenvalue has real part zero.
Then a trajectory that converges must eventually lie on the local stable manifold of the equilibrium, whose dimension is smaller than that of the set of profiles.
Since the best responses are locally Lipschitz continuous, the preimages of this manifold under the flow at integer times have measure zero, and so does their union.
Hence the trajectories from almost every initial profile do not converge, where ``almost every'' refers to Lebesgue measure on the affine hull of the set of profiles.

To obtain an attracting periodic orbit, we vary a parameter of the game until a pair of complex conjugate eigenvalues crosses the imaginary axis while all other eigenvalues have negative real parts.
The behavior near the equilibrium then depends on the sign of a cubic coefficient, the first Lyapunov coefficient, which we compute from the derivatives of the best responses up to order three.
If it is negative, the Hopf bifurcation theorem~\cite[Sections~3.4--3.5 and~5.2]{kuznetsov2004elements} gives a small attracting periodic orbit around the equilibrium for parameters slightly beyond the crossing, where the equilibrium is unstable.

\subsubsection{Lottery Blotto}\label{sec:failure:blotto}

Consider the example from \cref{sec:intro:results}, in which two players with a budget of $1 / 2$ each compete on three battlefields.
Their values are as follows.
\begin{center}
\begin{tabular}{lrrr}
\toprule
& Battlefield 1 & Battlefield 2 & Battlefield 3\\\midrule
Player 1 & 21 & 3 & 1\\
Player 2 & 1 & 3 & 21\\\bottomrule
\end{tabular}
\end{center}
At the unique equilibrium, the first player spends $(147, 121, 7) / 550$ on the three battlefields, and the second player spends the same amounts in reverse order.

At this equilibrium, small changes in the expenditures are amplified.
On the first battlefield, the first player spends $21$ times as much as her opponent.
If the opponent spends slightly more there, then by \eqref{eq:blotto:response}, at a fixed Lagrange multiplier, the first player's optimal expenditure increases by ten times the additional amount.
Since her budget is fixed, she has to spend less on the other two battlefields.
On the third battlefield the roles are reversed, so the opponent in turn reacts strongly to this decrease.

\begin{theorem}\label{thm:cycle:blotto}
For two players with budgets of $1 / 2$, the values in the table, and all positive speeds, the trajectories from almost every initial profile with positive expenditures do not converge.
For all prescribed speeds of the two players, changing only the common value of the second battlefield gives a game with a unique Nash equilibrium and an attracting periodic orbit along which all expenditures are positive.
More generally, for all $n, m \ge 2$ with $(n, m) \ne (2, 2)$ and all prescribed speeds, there is a game of the form in equation~\eqref{eq:blotto} with $n$ players and $m$ battlefields that has a unique Nash equilibrium and an attracting periodic orbit whose basin of attraction contains profiles in which all expenditures are positive.
\end{theorem}

For the first claim, we list the second player's expenditures in reverse order, so that both players have the same best-response function.
Let $\mu$ be an eigenvalue of the derivative of this function at the equilibrium, restricted to changes in the expenditures that sum to zero.
The linearization of the dynamics has eigenvalues $\lambda$ that satisfy
\[
    (\lambda + a_1)(\lambda + a_2) = a_1 a_2 \mu^2 .
\]
In this example, $\mu$ is not real and $\Re(\mu^2) = 92 / 63 > 1$.
It follows that for \emph{every} choice of speeds, one of the two solutions $\lambda$ has a positive real part.
Indeed, their sum $-(a_1 + a_2)$ is real, so their imaginary parts are opposite.
If both had nonpositive real parts, their product would have a nonnegative real part, but the product $a_1 a_2 (1 - \mu^2)$ has a negative real part.
Hence the equilibrium is unstable for all positive speeds.
The utilities are discontinuous where nobody spends on a battlefield, but by \cref{lem:blotto:limits}, no trajectory with positive expenditures converges to a profile in which some expenditure is zero.
Thus the first claim follows from the argument at the beginning of \cref{sec:failure:hopf}.

The first claim does not tell us how these trajectories behave in the long run.
For the second claim, we vary the value of the second battlefield until a pair of eigenvalues crosses the imaginary axis, and we show that the cubic coefficient is negative for all speeds.
The value at which the crossing occurs depends on the speeds.

With three players and two battlefields, the periodic orbit arises in a different way.
Take budgets proportional to $(13, 13, 2)$ and values $(w, 1)$, $(1, w)$, and $(1, 1)$, and give the small budget to a player with the lowest speed.
Near the equilibrium, each of the first two players spends more on the first battlefield when the others spend more there, whereas the third player spends less.
For a suitable $w \in (6, 11)$, which depends on the speeds, these responses produce an attracting periodic orbit.

\Cref{app:thm:cycle:blotto:proof} gives both calculations and extends the examples to more players and battlefields.
In both cases, the cubic coefficient is a rational function whose sign follows from the signs of finitely many integers, which we check by computer.

\paragraph{Games with small budgets.}
We now describe the examples that show sharpness in \cref{thm:small}, in which no player has more than a fraction of order $1 / (m \Lambda)$ of the total budget.
We start with the preceding example with two battlefields if $m = 3$ and with the one with three battlefields if $m \ge 4$, and we scale the largest budget to one.
For each of the remaining battlefields, we add $D = \lfloor \Lambda / 16 \rfloor$ players with budget one, who value this battlefield at $\Lambda$ and every other battlefield at one.
The original players value each new battlefield at one.
This increases the total budget to order $m \Lambda$.

The periodic orbit of the original players survives because the new players and the original players spend on different battlefields.
Suppose that only the $D$ players who value a new battlefield highly spend on it and that each of them spends her whole budget there.
Then the marginal utility of each of them on this battlefield is $\Lambda (1 - 1 / D) / D > 8$.
On any other battlefield, her marginal utility at zero expenditure is the reciprocal of the total expenditure there.
We show that near the periodic orbit, this total exceeds $1 / 8$ on every original battlefield, so she prefers to spend her whole budget on the battlefield that she values highly.
Conversely, the marginal utility of an original player at zero expenditure on a new battlefield is $1 / D$, and we show that her marginal utility on the original battlefields is larger.

The number of players depends only on $m$ and $\Lambda$, so we can prescribe all their speeds before we choose the budgets and values of the original players.
In \cref{app:blotto:small} we prove that the enlarged game still has a unique equilibrium and that the orbit attracts nearby profiles in which all expenditures are positive.

\subsubsection{Trading Post with CES Preferences}\label{sec:failure:markets}

We now describe the counterexamples in \cref{thm:ces}, in which all buyers have the same speed and the same fairness parameter $\alpha \notin [1, 2]$.
For $\alpha = 0$, the valuations are linear, and we can use \cref{thm:cycle:blotto}.
For the other values of $\alpha$, we arrange the buyers in a ring and first restrict each buyer to two neighboring goods.
Zheng, de Veciana, and Banchs~\cite[proof of Theorem~2, p.~9]{zheng2020constrained} use a ring of three operators and three base stations to show that sequential best responses can cycle in a network slicing game with minimum service requirements.
Our examples have no such requirements, and all buyers adjust continuously.

Suppose first that $0 < \alpha < 1$.
We take an odd number $n$ of buyers and goods.
Buyer $i$ bids mainly on good $i$ and makes a smaller bid on good $i + 1$.
Suppose that both neighbors of buyer $i$ increase their smaller bids by the same small amount.
Then buyer $i - 1$ bids more on good $i$, which raises the marginal utility of buyer $i$ there.
Buyer $i + 1$ bids less on good $i + 1$, since her budget is fixed, but this has a weaker effect on buyer $i$.
To equate her marginal utilities on the two goods again, buyer $i$ therefore reduces her smaller bid.
At this bid, the elasticity $H$ of her marginal utility from \cref{sec:budget:ces} is less than one, so the bid has to change by a larger factor than the marginal utility.
As a result, for suitable values her smaller bid falls by more than those of her neighbors increased.
Since $n$ is odd, such changes cannot alternate in sign all the way around the ring.
Instead, they travel around it, and in the mode that becomes unstable first, the phases of successive buyers differ by $\pi - \pi / n$, up to orientation.

For $\alpha > 2$, the bound $H \le 2$ in \cref{sec:budget:ces} fails, so a buyer's marginal utility on a good can rise by a larger factor than the other buyers' total bid on it.
We use pairs of identical buyers at successive positions of a ring and a single buyer who closes the ring.
Number the pairs $0, \ldots, L - 1$ and the single buyer $L$.
The buyers at position $i$ bid on goods $i - 1$ and $i$, with indices taken modulo $L + 1$, and at equilibrium they spend only a small fraction of their budgets on good $i - 1$.
When the pair at position $i + 1$ bids more on good $i$, both buyers at position $i$ want to move spending from good $i - 1$ to good $i$.
Each such move raises her partner's marginal utility on good $i$ relative to good $i - 1$, so the two buyers reinforce each other's changes.
Once they best respond to each other, their bids on good $i - 1$ can have changed by more, as a fraction of the budget, than the bids of the pair at position $i + 1$ on good $i$ that caused the change.
The changes shrink only at the single buyer and at the pair at position zero.
With sufficiently many pairs, the amplification at the other positions offsets this.

\Cref{app:ces:lower,app:ces:upper} show that in both constructions a pair of eigenvalues crosses the imaginary axis as we vary a parameter, and that the cubic coefficient is negative.
Finally, we give every buyer small positive values for all other goods, which preserves the attracting periodic orbit and the uniqueness of the equilibrium.

For $\alpha > 2$, convergence is restored if we add one buyer to this example.
Choose the small values to be the same for the two members of each pair.
Since identical buyers receive the same shares at equilibrium, only the single buyer can receive more than three-quarters of a good, and by \cref{thm:ces}(ii) she must do so for some good.
If we add a second buyer with her budget, values, and fairness parameter, the bids converge from every positive initial profile for all positive speeds.

Increasing the fairness parameter can also restore convergence.
Keep the buyers, budgets, and coefficients $v_{ij}$ of the example, and vary only the common fairness parameter.
When the speeds are equal, there is an attracting periodic orbit for the chosen $\alpha > 2$, whereas by parts~(i) and~(iii) of \cref{thm:ces}, the bids converge from every positive initial profile for the parameter two and for every parameter of at least $\log_2 \Gamma - 1$.

\subsubsection{Routing on Parallel Links}\label{sec:failure:route}

By \cref{thm:route}, the dynamics converge with two users on any number of parallel links and with any number of users on two parallel links.
The following examples show that we cannot replace two by three in either of these guarantees.

\begin{theorem}\label{thm:cycle:route}
On four parallel links, for all prescribed speeds of three users, there is a game in which the three users have equal demands, the Nash equilibrium is unique, and there is an attracting periodic orbit.
On three parallel links, there is such a game with four users when the speeds are $(1, 1, 1, M)$ for any $M > 32$, and with $36$ users when the speeds are equal.
In each case, the delay functions can be smooth, strictly increasing, and strictly convex, and all loads at the equilibrium and along the periodic orbit, as well as the corresponding best responses, are positive.
\end{theorem}

On some of the links, we choose delay functions whose second derivative at the equilibrium is large compared with their slope.
If the other users send more traffic over such a link, a user who keeps her marginal cost fixed reduces her own load by almost the same amount.
The total loads on the links then adjust quickly, whereas some changes in the division of these loads among the users are slow.
The slow changes depend on the small differences between the users' delay functions, and we choose these differences such that a pair of eigenvalues crosses the imaginary axis.
This involves only the first two derivatives of the delay functions at the equilibrium.
Changing the fourth derivative of a single delay function then changes the cubic coefficient without changing the linearization, so we can make this coefficient negative.
\Cref{app:thm:cycle:route:proof} gives the constructions for four and for three links.

\subsubsection{Routing with User-Specific Affine Delays}\label{sec:failure:affine}

We now show that convergence can fail whenever condition~\eqref{eq:affine:cut} in \cref{thm:affine} is violated, even if all users can take the same paths and the delays are zero without traffic.

\begin{theorem}\label{thm:cycle:affine}
Suppose that $n \ge 2$, $R \ge 1$, and $\lfloor n^2 / 4 \rfloor (R + R^{-1} - 2) > 4 (n + 1)$.
There is a directed acyclic network on which $n$ users each send one unit between the same source and destination and may use all paths.
The delays are $\ell_{ie}(S) = \beta_{ie} S$, with positive slopes of ratio at most $R$ on each edge.
The Nash equilibrium in edge flows is unique.
For every choice of positive speeds, the trajectories from almost every initial profile do not converge.
\end{theorem}

We first construct a game in which each user chooses a point in a square.
Since condition~\eqref{eq:affine:cut} fails, the quadratic form in \cref{sec:gap:affine} is negative in some direction on each resource.
We use this to choose the interactions such that if all users choose the same point near the center, the best response of each user is slightly farther from the center in the same direction.
On its own, this property would create other equilibria on the boundary of the square.
We therefore turn the direction of the best response slightly, so that a user also wants to move around the center.
The center is then the unique equilibrium, and we show that the dynamics are unstable in two directions for all positive speeds.

To realize this game by routing decisions, we use a network with three kinds of edges.
The middle edges produce the interactions of this game.
The edges before and after them make it expensive to change certain totals of the flows on the middle edges.
If these totals are fixed, the users can still redistribute their traffic in the two directions needed for the square, and in some additional directions in which the dynamics are stable.
In \cref{app:cycle:affine} we show that large but finite slopes on the outer edges suffice and that the same network works for all speeds.

\subsubsection{Two Users on a Series-Parallel Network}\label{sec:failure:series}

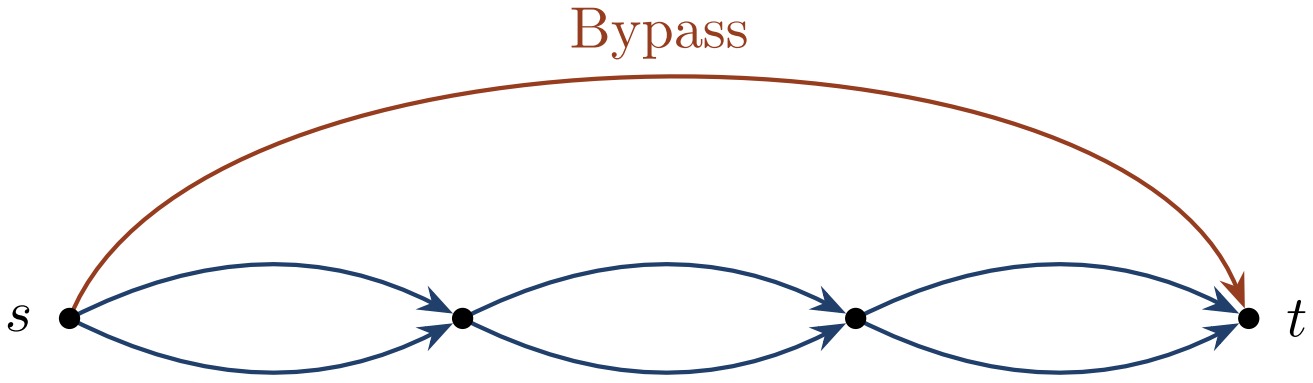
\begin{figure}[htbp]
\centering
\begin{tikzpicture}[x=2.6cm,y=1cm,>=Stealth,thick]
  \foreach \j in {0,1,2,3} \coordinate (v\j) at (\j,0);
  \foreach \i/\j in {0/1,1/2,2/3}{
      \draw[->,navy,shorten >=2pt] (v\i) to[bend left=27] (v\j);
      \draw[->,navy,shorten >=2pt] (v\i) to[bend right=27] (v\j);
  }
  \draw[->,rust,shorten >=2pt] (v0) .. controls (0.32,2.1) and (2.68,2.1) .. node[above] {Bypass} (v3);
  \foreach \j in {0,1,2,3} \fill (v\j) circle (2pt);
  \node[left=3pt] at (v0) {$s$};
  \node[right=3pt] at (v3) {$t$};
\end{tikzpicture}
\caption{Each user sends one unit of traffic from $s$ to $t$.}\label{fig:series}
\end{figure}

The convergence guarantee for two users on parallel links does not extend to networks formed by combining links in series and in parallel.
Consider the network in \cref{fig:series}, where both users can send traffic on every edge.
Each user decides how much traffic to send on the bypass and how to split the remaining traffic between two links at each of three stages.
When one user moves traffic onto the bypass, the other user may change both the amount of traffic that she sends through the three stages and its division at each stage.
Because the amount changes, we cannot apply the contraction argument of \cref{thm:route} to each stage separately.

\begin{theorem}\label{thm:cycle:series}
On the network in \cref{fig:series}, there are smooth, positive, strictly increasing, and strictly convex user-specific delays with a unique Nash equilibrium such that for every pair of positive speeds, the trajectories from almost every initial profile do not converge.
For each prescribed pair of speeds, the delays can also be chosen so that the equilibrium is unique and there is an attracting periodic orbit.
The equilibrium loads, the loads on the orbit, and the corresponding best responses are positive on every edge for both users.
\end{theorem}

The uniqueness of the equilibrium follows from an argument of Bhaskar, Fleischer, Hoy, and Huang~\cite[Lemma~3.3 and Theorem~3.4]{bhaskar2009equilibria} for two users on generalized series-parallel networks.
They point out in Section~5 of their paper that it also applies to the user-specific delays that we allow here.

As in \cref{sec:failure:route}, we choose delay functions with large second derivatives, so that each user almost offsets a small change in the other user's loads.
The derivatives of the two best responses are then $-I + \delta L_1$ and $-I + \delta L_2$ for a small $\delta > 0$ and two matrices $L_1$ and $L_2$ that depend on the delay functions.
All eigenvalues of each of these matrices are positive, but their sum can have a pair of eigenvalues with negative real parts.
In this case, the product of the two derivatives, which is $I - \delta (L_1 + L_2)$ up to terms of order $\delta^2$, has a pair of eigenvalues $\mu$ with $\Re \mu > 1$.
If one user's loads change slightly, and first the other user and then she herself best responds, the change is amplified.
Since the linearization of the dynamics has eigenvalues $\lambda$ with $(\lambda + a_1)(\lambda + a_2) = a_1 a_2 \mu$, the equilibrium is unstable for all positive speeds, as in \cref{sec:failure:blotto}.
This gives the first example.
For the second, we change the delay functions of one user until a pair of eigenvalues crosses the imaginary axis, and these functions can depend on the speeds (\cref{app:series}).

\subsection{Perturbing a Family of Periodic Orbits}\label{sec:failure:family}

In the following examples, the interactions between the players produce a rotation, and when a small parameter tends to zero, the limiting dynamics have a whole family of periodic orbits.
For small positive values of the parameter, a trajectory slowly moves from one of these orbits to the next.
We compute the change over one turn to first order.
If this change vanishes at one of the orbits and moves trajectories on either side toward it, the perturbed dynamics have an attracting periodic orbit nearby.

\subsubsection{Strongly Monotone Games}\label{sec:failure:rosen}

\begin{theorem}\label{thm:cycle:strong}
For all prescribed positive speeds, in each of the two settings below there is a game with smooth utilities on a product of boxes for which the map $F = (-\nabla_i u_i)_i$ is strongly monotone, the Nash equilibrium is in the interior and locally attracting, and there is also an attracting periodic orbit in the interior.
\begin{enumerate}[label=(\roman*)]
\item Two players have a scalar action and an action in $\R^2$, respectively.
\item Three players have scalar actions.
In this case, the utilities can be polynomials of degree at most six with $\partial^2 u_i / \partial x_i \partial x_j < 0$ for all $i \ne j$.
\end{enumerate}
In both settings, the best responses along the periodic orbit are in the interior.
\end{theorem}

In both constructions, the rotation comes from interactions between the players that cancel from the symmetric part of the Jacobian of $F$.
These interactions therefore do not affect strong monotonicity.

In the first construction, let $x$ be the first player's action and $(z, v)$ the second player's action.
The first player's utility contains the term $-K x z$ and the second player's utility the term $K x z$, where $K$ is a large number.
If we measure time in units of order $1 / K$, the dynamics tend to
\[
    x' = -z, \qquad z' = x, \qquad v' = \eta (x^2 - 1 / 2)
\]
as $K$ tends to infinity, where $\eta > 0$ is a small constant.
The last equation says that as the first player's action varies, the best response of the second player moves along a curve in $\R^2$ rather than along a line.
On an orbit on which $(x, z)$ moves around a circle of radius $r$, the coordinate $v$ changes by $\pi \eta (r^2 - 1)$ in each turn, so it returns to its initial value only if $r = 1$.
We add a small term to the first player's utility that couples her action with the second player's action.
We choose it such that it offsets the damping from the terms $-x_i$ in equation~\eqref{eq:br} if $r = 1$ and $v = 0$, where we measure $v$ at the times with $z = 0$ and $x > 0$.
If $r = 1$ and $v$ is close to zero, the radius changes in each turn by an amount that is, to first order, proportional to $-v$.
Hence $r$ and $v$ rotate slowly around the values $r = 1$ and $v = 0$.
Since the divergence of the vector field is a negative constant, this slow rotation contracts, and we obtain an attracting periodic orbit.

The second construction starts from a system that, in suitable coordinates, contracts in one direction and rotates in the orthogonal plane.
Let $r$ be the radius in this plane and $c > 0$ a parameter of the perturbation.
To leading order, the change in $r$ per turn is proportional to
\[
    r (-c A + B r^2 - C r^4),
\]
where $A, B, C > 0$.
For small $c > 0$, this expression is negative for small $r$, so the equilibrium is attracting.
The expression also has two positive roots, and it changes from positive to negative at the larger one, which gives an attracting periodic orbit.

The term $B r^2$, which lets the radius grow at intermediate values, does not contradict strong monotonicity.
Under pseudo-gradient dynamics, all marginal utilities are evaluated at the current profile, and strong monotonicity implies that a weighted distance to the equilibrium decreases.
In best-response dynamics, by contrast, the direction in which each player moves depends on her marginal utility at her own best response, i.e., at a different profile for each player.
The same difference appears in \eqref{eq:rows}, where each block row of the Jacobian is averaged along a different player's unilateral deviation.
Both constructions are in \cref{app:thm:cycle:strong:proof}.

\subsubsection{Strict Monotonicity and Local Instability}\label{sec:failure:strict}

If the game is strictly but not strongly monotone, the equilibrium itself need not be locally attracting.

\begin{theorem}\label{thm:cycle:strict}
The following strictly monotone games have boxes as action sets, smooth utilities that are uniformly strongly concave in the players' own actions, and a unique Nash equilibrium, which is interior.
\begin{enumerate}[label=(\roman*)]
\item For any prescribed positive speeds of three players, there is such a game with scalar actions, quartic utilities, and strictly negative cross-partials in which the equilibrium is unstable.
\item There is one such game, which is symmetric, with two players who each have a two-dimensional action, in which for every pair of positive speeds there are attracting periodic orbits arbitrarily close to the equilibrium.
\end{enumerate}
\end{theorem}

For part~(i), we use the same rotating plane as for three players in \cref{thm:cycle:strong}.
There, strong monotonicity requires a term that pushes trajectories toward the equilibrium in proportion to their distance from it, i.e., the term $-c A r$ in the change of the radius.
Under strict monotonicity, this term can be of order $r^3$ with a small coefficient.
The outward term $B r^3$ then dominates, even arbitrarily close to the equilibrium.

For part~(ii), we use two players who nearly match each other's actions, so that both actions stay close to a common point in the plane.
A small term in their utilities shifts their best responses in the tangential direction, which makes this point rotate around the equilibrium.
Since the curvature of the utilities depends on the direction, the same term also moves the point slightly outward.
We add a small cost that pulls the players toward the equilibrium.
We choose this cost such that near each of a sequence of radii tending to zero, the distance of this point from the equilibrium grows just below the radius and shrinks just above it.
For every pair of speeds, this gives an attracting periodic orbit near each sufficiently small radius in the sequence.
\Cref{app:strict} gives both constructions.

\subsubsection{Socially Concave Games with Unequal Speeds}\label{sec:failure:social}

We now explain the construction for part~(iii) of \cref{thm:social}: for any given speeds of at least three players that are not all equal, there is a socially concave game with an attracting periodic orbit.
We can give any further players strictly concave utilities that depend only on their own actions, so it suffices to consider three players.
Let $a_3$ be the largest of their speeds.
Since the speeds are not all equal, $2 a_3 > a_1 + a_2$.

\paragraph{The game.}
Each player has a scalar action, which she uses in two bilateral zero-sum games, one with each of the other players.
Let $v = x / \varepsilon$ be the action profile divided by a small parameter $\varepsilon > 0$.
We choose the games such that the marginal utilities of the three players from these interactions are
\[
    P = v_2 + \delta v_3, \qquad Q = -v_1 - \delta v_3, \qquad \delta (P + Q),
\]
where a second small parameter $\delta > 0$ scales the interactions of the third player with the first two.
The coefficients of the actions in these expressions form a skew-symmetric matrix, which produces a rotation.

Each player also has a strictly convex cost.
To keep the sum of the utilities equal to zero, we credit the costs of the first two players to the third player and divide the cost of the third player equally between the first two.
The marginal cost of each of the first two players rises steeply near zero to almost one in absolute value and stays close to one until her action is close to $1$ or $-1$.
Hence her best response is close to zero if her marginal utility $P$ or $Q$ from the interactions is below one in absolute value, and it is close to $1$ or $-1$ if this marginal utility is above one in absolute value.
The third player has a small cost, so her best response is close to the sign of $P + Q$.

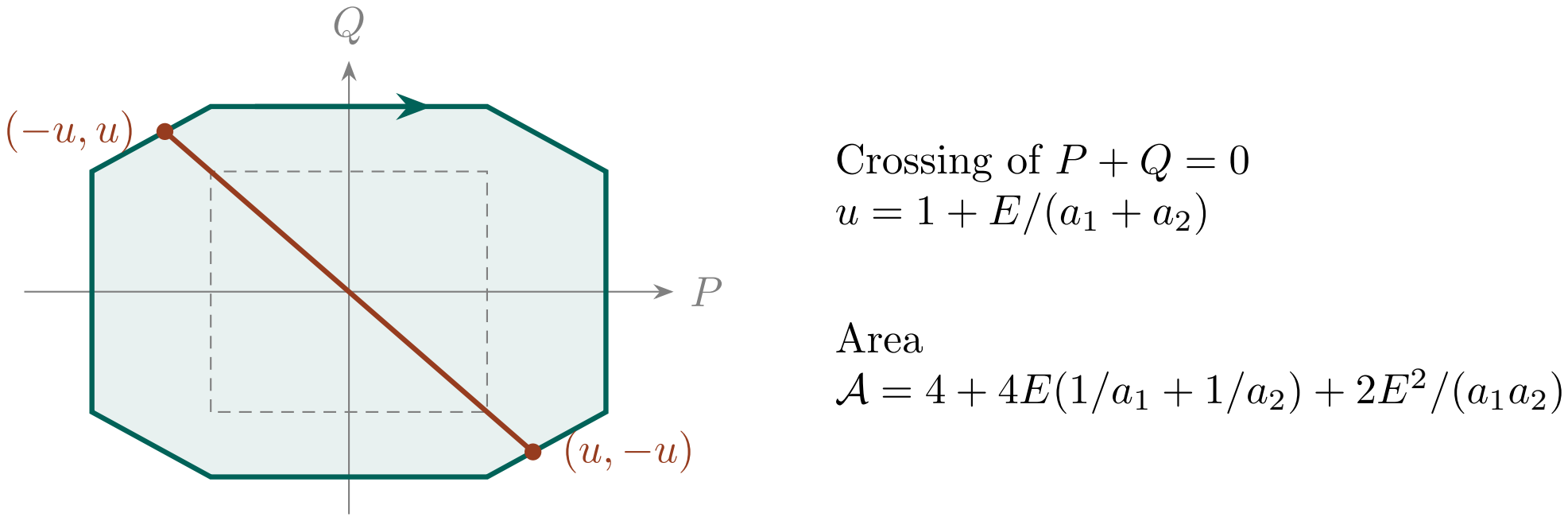
\begin{figure}[tb]
\centering
\begin{tikzpicture}[x=1.15cm,y=1cm,>=Stealth,font=\small]
\fill[sea!9] (-1,1.54)--(1,1.54)--(1.86,1)--(1.86,-1)--(1,-1.54)--(-1,-1.54)--(-1.86,-1)--(-1.86,1)--cycle;
\draw[gray,densely dashed] (-1,-1) rectangle (1,1);
\draw[->,gray] (-2.35,0)--(2.35,0) node[right] {$P$};
\draw[->,gray] (0,-1.85)--(0,1.92) node[above] {$Q$};
\draw[sea,very thick] (-1,1.54)--(1,1.54)--(1.86,1)--(1.86,-1)--(1,-1.54)--(-1,-1.54)--(-1.86,-1)--(-1.86,1)--cycle;
\draw[sea,very thick,->] (-.68,1.54)--(.6,1.54);
\draw[very thick,rust] (-1.332,1.332)--(1.332,-1.332);
\fill[rust] (-1.332,1.332) circle (2pt) node[left=3pt] {$(-u,u)$};
\fill[rust] (1.332,-1.332) circle (2pt) node[right=3pt] {$(u,-u)$};
\node[anchor=west,align=left] at (3.4,.85) {Crossing of $P + Q = 0$\\$u=1+E/(a_1+a_2)$};
\node[anchor=west,align=left] at (3.4,-.64) {Area\\$\mathcal A=4+4E(1/a_1+1/a_2)+2E^2/(a_1a_2)$};
\end{tikzpicture}
\caption{The limiting motion of the marginal utilities $(P, Q)$ on the level set with value $E$.
The best response of the third player changes sign at the two marked points.
The enclosed area grows quadratically with $E$, whereas the distance of the marked points from the origin grows linearly.}\label{fig:octagon}
\end{figure}

\paragraph{The rotation.}
We measure time in units of $\varepsilon$, and first let $\varepsilon$ and then $\delta$ tend to zero.
In the limit, away from the lines $P = \pm 1$ and $Q = \pm 1$, the best responses of the first two players are $\sigma(P)$ and $\sigma(Q)$, where $\sigma(z) = \operatorname{sgn}(z) \mathbf 1_{\{|z| > 1\}}$.
The marginal utilities then satisfy
\[
    P' = a_2 \sigma(Q), \qquad Q' = -a_1 \sigma(P).
\]
Since $a_1 \sigma(P) P' + a_2 \sigma(Q) Q' = 0$, the motion stays on a level set
\[
    a_1 [|P| - 1]_+ + a_2 [|Q| - 1]_+ = E .
\]
For $E > 0$, this set is an octagon, as in \cref{fig:octagon}, and we obtain one periodic orbit for each level $E$.

\paragraph{The change over one turn.}
For small $\varepsilon > 0$, two effects of order $\varepsilon$ slowly change the level $E$.
The term $-x_i$ in equation~\eqref{eq:br} damps the motion, and its effect over one turn is proportional to the area $\mathcal A(E)$ enclosed by the octagon.
To counteract it, we add a term to the utilities that couples the third player's action with a small odd function of the action of each of the first two players.
A parameter $\kappa \in (0, 1)$ scales this term.
Its effect depends on the two points where the octagon crosses the line $P + Q = 0$, because the best response of the third player changes sign there.

For a fixed $\delta > 0$, the motion in the limit $\varepsilon \to 0$ conserves a smooth energy, whose level sets approach the octagons as $\delta$ tends to zero.
We compute the change of this energy over one turn for small $\varepsilon$.
As $\delta$ tends to zero, the coefficient of $\varepsilon$ in this change tends to
\[
    8 \kappa a_3 \left(1 + \frac{E}{a_1 + a_2}\right) - (a_1 + a_2) \mathcal A(E) .
\]
The octagon approaches a square of area four as $E$ tends to zero.
In this limit the coefficient becomes $8 \kappa a_3 - 4 (a_1 + a_2)$, which is positive for some $\kappa < 1$ if and only if $2 a_3 > a_1 + a_2$.
This is where we use that the speeds are not all equal.
For larger $E$, the area term dominates, and the coefficient is negative.

In \cref{app:social} we fix a small $\delta > 0$ and choose $\kappa$ such that the coefficient of $\varepsilon$ vanishes at some level and has a negative derivative there.
For all sufficiently small $\varepsilon > 0$, there is then an attracting periodic orbit near this level.
The game is strongly monotone, so its equilibrium is also locally attracting by \cref{thm:rosen}.
When the speeds are equal, every trajectory of the same game converges to the equilibrium by part~(i) of \cref{thm:social}.

\subsection{Return Maps}\label{sec:failure:return}

In the following constructions, a cycle consists of several phases in which different players adjust, and we follow the trajectories through these phases one after the other.
We then study the return map, i.e., the map that takes a point on a surface crossing the cycle to the next point at which its trajectory crosses this surface in the same direction.

\subsubsection{Contests with Concave Valuations}\label{sec:failure:effort}

By \cref{thm:contest}, a contest with concave impact and value functions converges for all positive speeds if the impact functions are power functions, and by \cref{thm:units}, it converges for equal speeds and arbitrary concave impact functions if the value functions are linear.
If we allow arbitrary concave impact functions and a concave value function at the same time, convergence can fail even when the speeds are equal.

\begin{theorem}\label{thm:cycle:contest}
For every $n \ge 3$ and every $R \ge 1$, there is a game of the form in equation~\eqref{eq:contest} with $c_i(y) = y$ for every player, the same smooth, strictly increasing, and strictly concave value function $V_i = V$ for every player, and concave impact functions that are linear for all but two players, with the following property.
For all speeds with $\amax / \amin \le R$, the unique Nash equilibrium is locally attracting, and there is also an attracting periodic orbit.
Both the equilibrium and the periodic orbit are in the interior.
\end{theorem}

The game depends on the bound $R$.
Call the three players whose best responses vary along the periodic orbit $A$, $B$, and $D$.
The optimal impacts of $A$ and $B$ increase linearly with the total impact of the other players.
However, when $A$'s effort rises through a narrow range, the slope of her impact function drops by a large factor $M$.
Thus, for the same increase in the other players' impact, her optimal effort increases $M$ times as much above this range as below it.
The slope of $B$'s impact function also drops sharply, but by a smaller factor.
The impact function of $D$ is linear, and her optimal effort drops from one constant level to another when the combined impact of $A$ and $B$ rises through a narrow interval.

A cycle proceeds as follows.
While $A$ exerts little effort and reduces it further, the optimal effort of $D$ rises sharply to its higher level, and $D$ starts to raise her effort.
Once the combined impact of $B$ and $D$ is large enough, $A$'s optimal effort becomes very large, and her effort rises quickly.
The optimal effort of $D$ then drops again, and $D$ reduces her effort.
Player $B$ reacts strongly to the preceding increase in $D$'s effort, which keeps $A$'s optimal effort high for a while.
After that, the optimal effort of $A$ is again below the narrow range.
Since her effort decreases at most exponentially, it takes a time of order $\log M$ to return to this range, and meanwhile the efforts of $B$ and $D$ approach constant levels.
During this long time, the differences between trajectories that start at nearby profiles become very small.
We show that at these profiles, the derivative of the return map tends uniformly to zero as $M$ grows, so the return map is a contraction for large $M$.

In \cref{app:thm:cycle:contest:proof} we first carry out this argument for prescribed best responses and then choose a common value function $V$ that makes them optimal.
One value function suffices because the shares that the players would obtain at their best responses lie in disjoint intervals for different players.
The construction uses the curvature of $V$, so it does not settle whether the dynamics always converge for linear value functions when the speeds differ.

\paragraph{A contest with several prizes.}
In \cref{thm:cycle:contest}, the players have different impact functions, and the slopes of two of them drop sharply.
We next give an example in which all players have the same saturating impact function and only the speed of one player varies.
There are $m$ prizes, which are awarded in independent draws.
Each player chooses a single effort, which counts in all draws, and in each draw player $i$ wins with probability $p_i = f(y_i) / \sum_j f(y_j)$.
A player can use at most $k$ of the prizes that she wins, and each prize that she uses is worth $1 / m$ to her.
Her expected utility is $V_{m,k}(p_i) - c_i y_i$, where $c_i > 0$ is her cost per unit of effort and
\begin{equation}\label{eq:capped}
    V_{m,k}(p) = \frac{1}{m} \mathbb E[\min\{N, k\}], \qquad N \sim \operatorname{Binomial}(m, p).
\end{equation}
When $k = m$, the value function $V_{m,k}$ is linear, so \cref{thm:impact} gives convergence for all positive speeds with the impact functions $1 - e^{-y}$ and $y / (1 + y)$.
When $1 \le k < m$, it is strictly increasing and strictly concave, and \cref{thm:contest} still gives convergence for all positive speeds with power impact functions.

\begin{theorem}\label{thm:lottery}
Let $f(y) = 1 - e^{-y}$ or $f(y) = y / (1 + y)$.
There are integers $1 \le k < m$ and marginal costs $0 < c_1 = c_2 < c_3$ such that the three-player contest with impact function $f$, utilities $V_{m,k}(p_i) - c_i y_i$, and speeds $(1, 1, d)$ has the following properties.
The Nash equilibrium is unique and locally exponentially stable for every $d > 0$.
\begin{enumerate}[label=(\roman*), nosep]
\item For every $d \ge 1$, every trajectory starting with at least two positive efforts converges to the equilibrium.
\item For some $d \in (0, 1)$, there is also an attracting periodic orbit, along which all efforts and best responses are positive.
\item For all sufficiently small $d > 0$, every trajectory starting with at least two positive efforts again converges to the equilibrium.
\end{enumerate}
\end{theorem}

The proof gives the same conclusion for $f(y) = 1 - (1 + \beta y)^{-1 / \beta}$ with any $\beta > 0$.
This family includes $y / (1 + y)$ for $\beta = 1$ and tends to $1 - e^{-y}$ as $\beta$ tends to zero.

We now explain how the periodic orbit in part~(ii) arises.
The first two players have the same low cost, and the third player has cost $c_3 = 1 / 2$.
We choose $k / m$ slightly below $1 / 2$ and $m$ large, so that $V_{m,k}(p)$ is close to $\min\{p, k / m\}$.
The efforts of the first two players approach each other, so it suffices to study the plane on which these efforts agree.

At zero effort, the third player's marginal benefit from effort is $1 / s$, where $s$ is the sum of the other two impacts, because $f'(0) = V_{m,k}'(0) = 1$.
As $s$ approaches two, this benefit approaches her cost, and her optimal effort tends to zero.
When she exerts very little effort, the shares of the other two players are close to $1 / 2$, which is above $k / m$.
They can then reduce their efforts without losing many prizes that they can use.
As their impacts fall, the third player raises her effort.
This pushes the shares of the first two players below $k / m$, and because their costs are low, they respond by raising their efforts until their impacts are very close to one.
Such large efforts take a long time to undo, since the rate at which an effort decreases is at most the speed times the effort.
For an intermediate speed, this gives the third player time to reduce her effort almost to zero before the impacts of the other two players fall, and the cycle starts again.

Because of this delay, the trajectories that start on a certain short segment in the plane return to the interior of this segment.
The return map on the segment is increasing and analytic, so its difference from the identity has an isolated zero at which it changes from positive to negative.
This gives an attracting periodic orbit.

For the other two ranges of speeds, the limit set of every trajectory lies in the plane.
Since the equilibrium is locally attracting, the Poincar\'e--Bendixson theorem shows that every trajectory converges unless the plane contains a periodic orbit.
We exclude such orbits with Bendixson's criterion, for which we first restrict the region that such an orbit could visit.
If the third player adjusts sufficiently slowly, the first two players would have to stay close to their equilibrium given her current effort.
If she adjusts at least as fast as they do, their impacts would have to stay sufficiently far below one.
In both cases, the divergence of the vector field is negative in this region.
\Cref{app:thm:lottery:proof} gives the details and also shows that the periodic orbit in part~(ii) attracts trajectories that start off the plane.

\subsubsection{Charitable Giving}\label{sec:failure:gifts}

In the charitable giving game, all donors care about the total funding of a project, regardless of who contributes to it, and \cref{thm:gifts} gives convergence under several conditions on their preferences.
In general, however, both the individual gifts and the total funding of the projects can cycle.

\begin{theorem}\label{thm:cycle:gifts}
For any five positive speeds, there is a game with five donors and four projects in which every donor has increasing, strictly concave, quadratic benefits from the funding of each of her projects and the dynamics have an attracting periodic orbit.
The example can also be chosen with every project eligible for every donor.
\end{theorem}

Call the projects $A$, $B$, $C$, and $D$.
In the basic construction, one donor with a large budget gives to $A$, $B$, and $D$, and another one gives to $C$ and $D$.
These two donors adjust their gifts to keep the funding of each project close to a reference level.
Each of the other three donors has a smaller budget and two projects to choose from.
While two of them shift their gifts from one project to the other, the total funding of the projects approaches values at which these donors keep shifting at nearly constant rates.
Once one of them has almost exhausted her gift to a project, her budget constraint prevents her from continuing this shift.
The total funding then changes, and another donor who had been giving almost everything to one project starts to shift her gifts in the opposite direction.

The proof in \cref{app:cycle:gifts} arranges these changes in a cycle.
In each round, there are long intervals during which only one of the three smaller donors is still shifting her gifts appreciably.
Consider two trajectories that start at nearby profiles.
During such an interval, the differences between them in the total funding and in the gifts of the other two smaller donors shrink exponentially.
The interval ends for each trajectory when the gift of the remaining smaller donor reaches a prescribed amount, so this gift is the same for both trajectories at the end.
Once we know the total funding and the gifts of the smaller donors, we also know the gifts of the two large donors.
Indeed, if we subtract the gifts of the smaller donors, the rest on $A$ and $B$ comes from the first large donor and the rest on $C$ from the second, and the budgets determine their gifts to $D$.
The rest of the round can enlarge the differences only by a bounded factor.
Hence the return map is a contraction, which gives an attracting orbit.

To allow every donor to give to every project, we give her sufficiently low marginal benefits on the additional projects.
Her best response never uses them, and any initial gifts to them decay exponentially.
By \cref{thm:gifts}, the gifts still converge to an equilibrium from all profiles sufficiently close to the set of Nash equilibria.

\subsection{Prescribing a Periodic Trajectory}\label{sec:failure:prescribed}

If we prescribe a trajectory $x(t)$ and the speeds, the dynamics determine the actions $b_i = x_i + \dot x_i / a_i$ toward which the players move.
In the following constructions, we first choose a periodic trajectory and then find utilities for which these actions are best responses.

\subsubsection{A Sharp Curvature Bound for Socially Concave Games}\label{sec:failure:curvature}

\Cref{thm:social:robust} guarantees convergence in a socially concave game if the speeds are sufficiently close, depending on how much the curvature of the utilities varies.
The bound is sharp if we allow the dimensions of the action spaces to vary.
As in that theorem, $\kappa$ bounds the factor by which the curvature in each player's own action can vary along a fixed direction.

\begin{theorem}\label{thm:social:sharp}
For every $\kappa$ and $R > 1$ with $(\kappa - 1)(R - 1)^2 > R$, there is a three-player game satisfying the social concavity, smoothness, and curvature assumptions of \cref{thm:social:robust} in which the dynamics with speeds $(1, 1, R)$ have a nonconstant periodic trajectory.
All actions and best responses along the trajectory are interior.
\end{theorem}

Recall the worst case in the proof of \cref{thm:social:robust}, which we explained in \cref{sec:gap:social}.
On the segment from a slow player's action to her best response, the curvature of her utility is high on the first fraction $1 - 1 / R$ of the way and low on the rest.
In the example, the two slow players choose the same action along the trajectory, and the fast player's action changes the curvature of their utilities.
We arrange for the curvature along each of these segments to come close to the worst case, at every point of the trajectory.

The proof in \cref{app:social:sharp} represents an action by the coefficients of a trigonometric polynomial, and the actions change over time by translating these polynomials.
The feasible sets are invariant under translation, and translating the polynomials of all players by the same amount leaves every utility unchanged.
Thus it suffices to check the best responses at one instant.
We first choose the slow players' costs such that the curvature is close to the worst case, and we then choose the remaining terms in the utilities to make the desired responses optimal.

In contrast to the example in \cref{sec:failure:social}, we show only that there is a periodic trajectory, not that it attracts nearby trajectories.

\subsubsection{Routing with Common Cubic Delays}\label{sec:failure:cubic}

On parallel links whose delays are powers with a common exponent, the dynamics converge for all positive speeds (\cref{thm:future:power}).
On a general network with common cubic delays, convergence can fail when the speeds are very different, even if every user has only two paths.
The following example proves the negative part of \cref{thm:future:loads}.

\begin{theorem}\label{thm:cycle:cubic}
There is a finite directed acyclic network with delay $S^3 / 3$ on every edge.
Each user sends one unit of traffic from her source to her destination and has exactly two paths between them, with no internal vertex in common.
The unique Nash equilibrium is interior and locally exponentially attracting for all positive speeds.
There is a fixed partition of the users into two nonempty groups such that, for every $R \ge 4000$, there is also an attracting periodic orbit when the first group adjusts $R$ times as fast as the second.
On each such orbit, both the current flows and the best responses split every user's traffic strictly between her two paths.
\end{theorem}

In this example, all users evaluate the delay on an edge in the same way, but at their best responses they evaluate it at different loads.
Indeed, a user's marginal cost at her best response depends on the total load that would result if she alone switched to this response.
Even on the same edge, these totals can differ considerably between a slow user who is far from her best response and a fast user who is already close to hers.

We start with a congestion game in which each user chooses a point in a polytope, which determines her loads on all resources.
We prescribe a periodic trajectory and hence also the best responses that would generate it.
We then choose the resources so that each user's marginal cost at her prescribed response is orthogonal to every feasible change in this response.
In particular, every comparison with a future action in \cref{sec:future:comparison} holds with equality.
We make the loads oscillate at frequencies one and two.
For example, on one resource a slow user sends $15 + 3 \sin t + \sin 2 t$, and the fast users together send $7 - 5 \sin t - 3 \sin 2 t$.
The cubic marginal costs mix these two frequencies.
By adding copies of the resources with different phases, we reduce the optimality conditions for the oscillating coordinates to canceling two sine and two cosine coefficients for each group of users.
We choose additional resources to cancel them and show that the resulting orbit attracts nearby trajectories.
This involves finitely many numerical inequalities, which we check by computer in exact arithmetic.

To implement the game on a network, we represent each coordinate of a user's action by a group of users, each of whom splits her traffic between two paths.
We use congestion on additional edges to enforce the relations between the coordinates approximately.
The proof in \cref{app:cubic} shows that the attracting orbit survives this approximation and that the construction introduces no additional routes.

To obtain one network for all $R \ge 4000$, we first construct a network that works for all sufficiently large $R$, using the limit in which the fast users immediately equilibrate given the slow users' actions.
For each of the remaining ratios, we construct a network with an attracting orbit that persists under small changes of the ratio.
Since these ratios form a compact interval, finitely many of these networks suffice, and we take the disjoint union of all networks.
For any given ratio, one component follows an attracting orbit while the others stay at their locally attracting equilibria.
Thus the network and the two groups are fixed, although the component on which the traffic oscillates can depend on the ratio.
We do not know the smallest ratio of the speeds or the smallest number of users for which such an example is possible.

\section*{Acknowledgments}
\addcontentsline{toc}{section}{Acknowledgments}

The author completed part of this work while at the University of Oxford, where he was supported by EPSRC Grant EP/X040461/1, ``Optimisation for Game Theory and Machine Learning.''
He was also partially supported by ERC Grant 101198689.

\paragraph{Use of AI.}
The author's initial work focused on the use and limitations of the Nash gap as a Lyapunov function (\cref{sec:gap}).
He studied Tullock contests, socially concave games, and games satisfying Rosen's condition of diagonal strict concavity.
This work also included some of the corresponding non-convergence results in \cref{sec:failure}.

The author subsequently made extensive use of AI tools in both the research and the writing of this paper.
The primary tool was OpenAI's Codex, with additional assistance from Anthropic's Claude Code in writing and verification.

The author and the AI tools jointly developed the Lyapunov function based on spherical inversion in \cref{sec:inv}.
Under the author's guidance, the AI tools identified relevant ideas from the literature, developed and refined many of the arguments in \cref{sec:area,sec:future,sec:budget}, and applied these and other techniques to a range of economic models.

The AI tools worked out most of the proofs added after the initial version of this work.
They also produced a preliminary draft of the expanded paper and assisted the author in preparing the figures and writing the code.

The author guided the research, including the choice of questions and techniques to pursue, evaluated the significance of the results, and selected the results and economic applications to include.
He organized the paper, rewrote parts of it, and developed the explanations of the intuition behind the techniques and results.

\clearpage
\bibliographystyle{alpha}
\phantomsection
\addcontentsline{toc}{section}{\refname}
\bibliography{ref}
\clearpage

\appendix
\crefalias{section}{appendix}
\crefalias{subsection}{subappendix}
\crefalias{subsubsection}{subsubappendix}
\hypersetup{bookmarksdepth=2}
\setcounter{tocdepth}{1}
\addtocontents{toc}{\protect\setcounter{tocdepth}{1}}
\section*{Guide to the Proofs}\label{app:guide}
\addcontentsline{toc}{section}{Guide to the Proofs}
\begin{center}\small
\renewcommand{\arraystretch}{1.1}
\begin{tabularx}{\linewidth}{@{}Y L{.29\linewidth} L{.23\linewidth}@{}}
\toprule
Topic & Convergence & Counterexamples\\
\midrule
Quadratic potential functions, and two players with scalar actions & \cref{app:prop:potential:proof,app:thm:plane:proof} & \cref{sec:area:plane}\\\addlinespace[3pt]
Strategic complements, bounds on influence, and local public goods & \cref{app:thm:order:proof,app:area:curve,app:influence,app:thm:public:proof} & \cref{app:thm:order:proof,app:influence,app:thm:public:proof}\\\addlinespace[3pt]
Aggregative games & \cref{app:thm:aggregate:proof,app:thm:inv:proof,app:additive} & \cref{app:thm:aggregate:proof,app:additive}\\\addlinespace[3pt]
Socially concave games & \cref{sec:gap:social,app:thm:social:proof,app:thm:social:robust:proof} & \cref{app:social,app:social:sharp}\\\addlinespace[3pt]
Networks of bilateral conflicts & \cref{sec:gap:conflict} & \cref{app:thm:conflict:proof}\\\addlinespace[3pt]
Monotone games & \cref{app:thm:rosen:proof,app:null,app:thm:spectrum:proof,app:cor:graph:proof} & \cref{app:cor:graph:proof,app:thm:cycle:strong:proof,app:strict}\\\addlinespace[3pt]
Contests and the Kelly mechanism & \cref{app:thm:contest:proof,app:thm:impact:proof,app:thm:units:proof,app:cor:risk:proof,app:cor:auction:proof} & \cref{app:thm:cycle:contest:proof,app:thm:lottery:proof}\\\addlinespace[3pt]
Congestion games with common delays & \cref{app:prop:loads:proof,app:thm:loads:proof,app:thm:future:loads:proof,app:future:cubic} & \cref{app:thm:loads:proof,app:cubic}\\\addlinespace[3pt]
Congestion games with user-specific affine delays & \cref{app:affine} & \cref{app:cycle:affine}\\\addlinespace[3pt]
Routing on parallel links and on a series-parallel network & \cref{app:thm:route:proof,app:route:many,app:quartic,app:thm:future:power:proof} & \cref{app:thm:cycle:route:proof,app:series}\\\addlinespace[3pt]
Trading Post with CES preferences and with perfect complements & \cref{app:thm:ces:proof,app:thm:leontief:proof} & \cref{app:ces,app:thm:leontief:proof}\\\addlinespace[3pt]
Lottery Blotto with two battlefields & \cref{app:cor:two:proof,app:selection,app:thm:equal:proof} & \cref{app:thm:equal:proof,app:thm:cycle:blotto:proof}\\\addlinespace[3pt]
Lottery Blotto with proportional or nearly proportional values & \cref{app:cor:common:proof,app:balanced,app:values} & ---\\\addlinespace[3pt]
Lottery Blotto with bounded disagreement, small budgets, or bounded winning probabilities & \cref{app:thm:disagreement:proof,app:thm:small:proof,app:thm:future:small:proof,app:shares} & \cref{app:shares:sharp,app:thm:cycle:blotto:proof,app:blotto:small}\\\addlinespace[3pt]
Cournot competition & \cref{app:thm:cournot:proof,app:thm:future:power:proof} & \cref{app:thm:cournot:proof}\\\addlinespace[3pt]
Charitable giving & \cref{sec:budget:gifts,app:gifts} & \cref{app:cycle:gifts}\\
\bottomrule
\end{tabularx}
\end{center}
\noindent\Cref{app:rates} collects the rates of convergence in three tables and proves the bounds that we do not prove together with the respective theorems.
\Cref{app:checks} lists the finite calculations that we verify by computer.
For Lottery Blotto and Trading Post, \cref{app:boundary} shows that best responses exist at all limit points.

\section{Preliminaries and Area Contraction}\label{app:area}

\subsection{Existence of Trajectories and Limit Sets}\label{app:existence}

We first show that the discrete updates in \cref{sec:model:dynamics} have a trajectory as a limit.
We interpolate linearly between consecutive profiles.
The resulting paths lie in $X$ and have a common bound on their velocities.
Hence, as $h$ tends to zero, a subsequence converges uniformly on compact time intervals to a Lipschitz path $x(t)$.

Consider a time $t$ at which this path is differentiable, and consider the set of velocities that equation~\eqref{eq:br} allows at $x(t)$.
This set is compact and convex, and it varies upper semicontinuously with the profile.
Let $\eps > 0$.
Since $x$ is continuous and the convergence is uniform on compact time intervals, we can choose an interval around $t$ so short that, for all sufficiently small $h$ in the subsequence, the velocity on every step that meets this interval is within $\eps$ of this set.
By convexity, the average velocity over the interval is also within $\eps$ of the set.
With the interval fixed, these averages converge to the difference quotient of the limiting path as $h$ tends to zero.
Letting the interval shrink to $t$ and then $\eps$ tend to zero shows that $\dot x(t)$ belongs to the set, i.e., $x$ satisfies equation~\eqref{eq:br} at $t$.

The same argument shows that through every point of a limit set passes a complete trajectory that stays in the limit set.
We state this in a form that also covers other vector fields.
Let $V$ be an upper semicontinuous correspondence with nonempty compact convex values on the closure of a bounded trajectory $x$, and suppose that $\dot x(t) \in V(x(t))$ for almost every $t$.
This holds for equation~\eqref{eq:br} under the assumptions of \cref{sec:model:games}, and for the trajectories of a continuous vector field.
Let $z$ be a point of the limit set, and let $t_k \to \infty$ be times with $x(t_k) \to z$.
The translated trajectories $x(t_k + \cdot)$ are bounded and have a common bound on their velocities, so a subsequence converges uniformly on compact time intervals to a function on $\R$ that equals $z$ at time zero.
All values of this function are limit points of $x$, and by the argument above, its velocity satisfies the same condition for almost every time.

In some models, best responses do not exist at some profiles on the boundary.
There we apply this fact to a continuous extension of the vector field, or we first show that the limit set does not contain such profiles.

\subsection{Speeds Whose Ratio Changes over Time}\label{app:switching}

We now prove the claim in \cref{sec:model:dynamics} about players who take turns.
The best responses of the two players are the points of $[-1, 1]$ closest to $2 x_2$ and to $-2 x_1$, respectively.
Fix $M > 1$, and call the interval $[k, k + 1)$ turn $k$, for each integer $k \ge 0$.
Let the speeds be $(M, 1 / M)$ on even turns and $(1 / M, M)$ on odd turns.

Consider a turn $k$ in which player 1 moves fast and $|x_1| \le 2 |x_2|$ at its start.
Let $m = \max_{k \le t \le k + 1} |x_2(t)|$.
At the start of the turn, $|x_1| \le 2 m$.
During the turn, $x_1$ moves toward best responses of absolute value at most $2 m$, so $|x_1| \le 2 m$ at all times and hence $|\dot x_2| \le 5 m / M$.
Let $r_k$ be the absolute value of the slow player's action at the start of turn $k$.
Then $m \le r_k + 5 m / M$, so $m = O(r_k)$.
The fast player's best response changes by at most $10 m / M$ during this turn, and by equation~\eqref{eq:average} her initial action has weight $e^{-M}$ at the end.
Thus if the slow player starts at $s$, she ends at $s + O(r_k / M)$, and the fast player ends within $O(r_k / M)$ of her best response to $s$.
Since the fast player becomes the slow player on the next turn,
\[
    r_{k + 1} = \min\{2 r_k, 1\} + O(r_k / M).
\]
For large $M$, it follows that $|x_2| \le 2 |x_1|$ at the start of the next turn, so the same argument applies with the roles of the players exchanged.

Suppose that $r_0 = |x_2(0)| > 0$ and $|x_1(0)| \le 2 r_0$, as for the initial profile $(0, \eps)$.
Then the sequence $r_k$ grows by a factor of at least $3 / 2$ from turn to turn until it exceeds $1 / 2$.
From then on, the player who moves fast ends every turn near the boundary of $[-1, 1]$.
Player 1's best response has the same sign as her opponent's nonzero action, and player 2's has the opposite sign.
Hence, after one more turn, every turn ends near a corner of the square $[-1, 1]^2$, and the trajectory visits neighborhoods of the four corners in cyclic order.
In particular, it does not converge.

\subsection{Proof of Proposition~\ref{prop:potential}}\label{app:prop:potential:proof}
\begin{proof}
Let $b$ be the profile of best responses to $x$, let $d = b - x$, and let $J = \sum_i [H(x) - H(b_i, x_{-i})]$ be the sum of the quantities $\Delta_i$ of \cref{sec:model:potential}.
Throughout the proof, $C$ denotes a positive constant that depends only on the game and may change from one inequality to the next.
Along a trajectory, $H(x(t))$ is nonincreasing, so it converges to a limit $c$.
By \cref{sec:model:potential}, $J(x(t)) \to 0$, and every limit point of the trajectory is a Nash equilibrium.
Since $H$ is strongly convex in each player's action and $b_i$ minimizes $H(\cdot, x_{-i})$ over $X_i$, there is $\mu > 0$ with $J \ge \mu \|d\|^2 / 2$, so $d(t) \to 0$.
Each best response minimizes a strongly convex quadratic function of $y_i$ whose linear term is affine in $x_{-i}$.
Hence it is the projection of an affine function of $x_{-i}$ onto $X_i$ in a fixed inner product, and it is Lipschitz continuous.

By optimality, $-\nabla_i H(b_i, x_{-i})$ lies in the normal cone $N_{X_i}(b_i)$.
Since $H$ is quadratic, replacing $x_{-i}$ by $b_{-i}$ changes this gradient by at most $C \|d\|$, and hence
\[
    \dist\big(0, \nabla H(b) + N_X(b)\big) \le C \|d\| .
\]
A second-order expansion of $H$ also gives $|H(x) - H(b) - J| \le C \|d\|^2$, since only the terms of $H$ that involve the actions of two different players contribute to $H(x) - H(b) - J$.

We next show that every Nash equilibrium $z$ with $H(z) = c$ has a neighborhood on which
\begin{equation}\label{eq:potential:loj}
    |H(y) - c| \le C \dist\big(0, \nabla H(y) + N_X(y)\big)^2 .
\end{equation}
Let $F$ be the face of the polytope $X$ that contains $y$ in its relative interior, and let $L$ be the linear subspace parallel to $F$.
Since $X$ has finitely many faces, every face that contains points arbitrarily close to $z$ contains $z$, so $z \in F$ if $y$ is close enough to $z$.
Every vector in $N_X(y)$ is orthogonal to $L$, so the projection of $\nabla H(y)$ onto $L$ has norm at most $\dist(0, \nabla H(y) + N_X(y))$.
If the projection of $\nabla H(z)$ onto $L$ is nonzero, the right side of \eqref{eq:potential:loj} is bounded away from zero near $z$, whereas the left side is small, so \eqref{eq:potential:loj} holds near $z$.
Otherwise, since $H$ is quadratic and $y - z \in L$, the projection of $\nabla H(y)$ onto $L$ equals $Q (y - z)$, where $Q$ is the restriction of the Hessian of $H$ to $L$, and $H(y) - c = (y - z)^\top Q (y - z) / 2$.
If $Q = 0$, then $H(y) = c$.
Otherwise, let $\lambda$ be the smallest absolute value of a nonzero eigenvalue of $Q$.
Writing $y - z$ in an orthonormal basis of eigenvectors of $Q$ shows that $|(y - z)^\top Q (y - z)| \le \|Q (y - z)\|^2 / \lambda$, also when $Q$ is singular.
Since there are finitely many faces that contain $z$, this proves \eqref{eq:potential:loj}.

The set of limit points of the trajectory is compact, and $H = c$ on it.
Since $d(t) \to 0$, the profile $b(t)$ also approaches this set, so by compactness \eqref{eq:potential:loj} holds for $y = b(t)$ with a uniform constant at all large times $t$.
For $r(t) = H(x(t)) - c \ge 0$ and all large $t$, the bounds above and $J \ge \mu \|d\|^2 / 2$ give
\[
    r \le J + |H(x) - H(b) - J| + |H(b) - c| \le J + C \|d\|^2 \le C J .
\]
By \cref{sec:model:potential}, the upper right derivative of $r$ is at most $-\amin J \le -(\amin / C) r$, so $r$ decays exponentially.
Moreover, while $r > 0$, the upper right derivative of $\sqrt r$ is at most
\[
    -\frac{\amin J}{2 \sqrt r} \le -\frac{\amin \sqrt J}{2 \sqrt C}
    \le -\frac{\amin}{C} \|d\| \le -\frac{\amin}{C \amax} \|\dot x\| .
\]
If $r$ vanishes at some time, then $J$ and hence $d$ vanish from that time on, so the trajectory stays at a Nash equilibrium.
Thus the length of the trajectory after time $t$ is at most $C (\amax / \amin) \sqrt{r(t)}$, which decays exponentially.
Hence the trajectory converges to a Nash equilibrium, and the distance to its limit decays exponentially.
\end{proof}

\subsection{Proof of Theorem~\ref{thm:plane}}\label{app:thm:plane:proof}
\begin{proof}
As in \cref{sec:area:plane}, let $b_1(y)$ and $b_2(x)$ be the best responses of the two players, and extend them to all real arguments by their values at the endpoints of the action intervals.
The vector field
\[
    F(x, y) = \big(a_1 (b_1(y) - x), a_2 (b_2(x) - y)\big)
\]
is continuous on $\R^2$.
By Peano's theorem and \eqref{eq:average}, a trajectory exists from every initial profile in the rectangle $X = X_1 \times X_2$ and stays in $X$.
Since $F$ is continuous, every trajectory is continuously differentiable.

\paragraph{The flux identity.}
Let $\Gamma$ be a rectifiable simple closed curve that encloses a region of area $A$.
The outward flux of $F$ across $\Gamma$ is the integral $\oint_\Gamma F_1 \dd y - F_2 \dd x$ along the positively oriented curve.
The terms $a_1 b_1(y) \dd y$ and $-a_2 b_2(x) \dd x$ integrate to zero, since $b_1$ depends only on $y$ and $b_2$ only on $x$.
The remaining terms give $-a_1 \oint_\Gamma x \dd y + a_2 \oint_\Gamma y \dd x = -(a_1 + a_2) A$.
Thus the outward flux across $\Gamma$ is $-(a_1 + a_2) A < 0$.

\paragraph{A trajectory does not return to a point.}
Suppose that a trajectory visits the same point at times $t_0 < t_1$ but is not constant on $[t_0, t_1]$.
We show that the trace of the trajectory on $[t_0, t_1]$ contains a rectifiable simple closed curve with zero outward flux, which contradicts the flux identity.
Choose a time in $[t_0, t_1]$ at which the velocity is nonzero, and let $q$ be the corresponding point.
Since the velocity at $q$ is nonzero, the times in $[t_0, t_1]$ at which the trajectory visits $q$ are isolated.
If there are several of them, we replace $[t_0, t_1]$ by the interval between two consecutive visits, so that the closed path visits $q$ only once.
Since the velocity at $q$ is nonzero, a short arc of the path around $q$ is simple.
The rest of the closed path is a compact set that does not contain $q$, so the interior of a sufficiently short arc around $q$ does not meet the rest of the path.
The rest of the path also connects the two endpoints of the short arc.
Among the paths in this compact set that connect the two endpoints there is a shortest one, by the Arzel\`a--Ascoli theorem applied to constant-speed parametrizations and the lower semicontinuity of length.
A shortest path does not visit any point twice, since otherwise we could remove a loop and shorten it.
Together with the short arc, it forms a rectifiable simple closed curve $\Gamma$ contained in the trace of the trajectory.

At every point of $\Gamma$ at which its arclength parametrization is differentiable and $F \ne 0$, the tangent of $\Gamma$ is parallel to $F$.
To see this, consider points of $\Gamma$ that converge to such a point $z$, and times at which the trajectory visits these points.
A subsequence of these times converges to a time at which the trajectory visits $z$ with velocity $F(z) \ne 0$, so the secants from $z$ to these points become parallel to $F(z)$.
Thus the outward component of $F$ vanishes almost everywhere on $\Gamma$, and the flux across $\Gamma$ is zero.
This contradicts the flux identity.
Hence a trajectory can visit a point twice only if it stays at this point during the time in between.

\paragraph{Every limit point is an equilibrium.}
Suppose that some limit point $p$ of a trajectory satisfies $F(p) \ne 0$.
Choose a short closed segment $\Sigma$ through $p$, centered at $p$, and transverse to $F$, such that $F$ has a positive component along a fixed unit normal of $\Sigma$ at every point of $\Sigma$.
We also choose the endpoints of $\Sigma$ off the trajectory.
Near $p$ this normal component of $F$ is bounded away from zero, so every visit of the trajectory close to $p$ is followed or preceded within a short time by a crossing of $\Sigma$ close to $p$.
Hence the trajectory crosses $\Sigma$ infinitely often, at points that accumulate at $p$.
All crossings are in the same direction, and the times of crossings are isolated.

Consider two successive crossings at points $q$ and $q'$ of $\Sigma$.
By the previous step, $q \ne q'$, and the arc of the trajectory from $q$ to $q'$ visits a point twice only if it stays at this point in between.
Collapsing each such time interval to a single time, we obtain a simple arc from $q$ to $q'$.
This arc meets $\Sigma$ only at its endpoints, so together with the segment of $\Sigma$ between $q'$ and $q$ it forms a simple closed curve.
The flux across the arc is zero, so by the flux identity the flux across the segment is negative, i.e., $F$ points into the enclosed region along the segment.
To fix ideas, draw $\Sigma$ vertically with $F$ pointing to the right, and suppose that $q'$ lies above $q$.
Then the closed curve runs down the segment from $q'$ to $q$, and the enclosed region lies to the right of the segment.
Since the arc arrives at $q'$ from the left, the part of $\Sigma$ just above $q'$ lies inside the region, and since the arc does not meet $\Sigma$ between its endpoints, the whole part of $\Sigma$ above $q'$ lies inside the region.
Similarly, the part of $\Sigma$ below $q$ lies outside.
After the crossing at $q'$, the trajectory is inside the region.
It cannot cross the arc, since it would then visit a point of the arc twice without staying there in between, and it cannot leave across the segment, since $F$ points into the region there.
Hence the next crossing lies above $q'$.
The same argument applies if $q'$ lies below $q$, with the directions reversed.
Thus the successive crossings move monotonically along $\Sigma$, and they converge to $p$.

As a consequence, the segments between successive crossings become arbitrarily short.
Since $F$ is bounded on $\Sigma$, the flux across these segments, and hence by the flux identity the areas of the enclosed regions, tend to zero.
On the other hand, suppose for definiteness that the crossings increase toward $p$.
Then every enclosed region contains the part of $\Sigma$ above the later of its two crossings, and in particular a fixed segment $\Sigma'$ of $\Sigma$ above $p$.
Let $D$ be a small disk centered at an interior point of $\Sigma'$.
In a rectangle around $D$, the horizontal component of $F$ is bounded away from zero and the vertical component is bounded.
If a late arc between successive crossings entered $D$, we could follow it backward from a point to the right of $\Sigma$, or forward from a point to the left, until it crosses $\Sigma'$ before leaving this rectangle.
This is impossible, since the arc meets $\Sigma$ only at its endpoints, which lie below $p$ and hence outside the rectangle when $D$ is small.
The late segments between crossings also miss $D$, since they converge to $p$.
Thus the boundaries of the late regions miss $D$, and since the regions contain the center of $D$, they contain $D$.
This contradicts the fact that their areas tend to zero.
Hence every limit point is an equilibrium.

\paragraph{Convergence to a single equilibrium.}
The set of limit points of the trajectory is compact and connected, and it consists of equilibria.
Every equilibrium has the form $(x, b_2(x))$ with $b_1(b_2(x)) = x$.
Suppose that the set of limit points contains two distinct equilibria.
Then its projection onto the first coordinate contains a nondegenerate interval $I$, and $b_1(b_2(x)) = x$ for all $x \in I$.
Thus $b_2$ is injective and continuous on $I$, and hence strictly monotone there.
Let $x_- < x_+$ be two points in the interior of $I$, and let $R$ be the rectangle with opposite corners $(x_-, b_2(x_-))$ and $(x_+, b_2(x_+))$.
The function $b_2$ maps $[x_-, x_+]$ onto the interval of second coordinates of $R$, and $b_1$ maps this interval back onto $[x_-, x_+]$.
Thus at every profile in $R$, both best responses lie in $R$.
We claim that the interior of $R$ is forward invariant, even though trajectories need not be unique.
Indeed, suppose that a trajectory is in the interior of $R$ from time $s$ until it first reaches the boundary of $R$.
By \eqref{eq:average}, until then the distance of each coordinate from each side of $R$ is at least its positive distance at time $s$ multiplied by $e^{-\amax (t - s)}$, so the boundary is never reached.
An equilibrium $(x, b_2(x))$ with $x_- < x < x_+$ is a limit point in the interior of $R$.
Hence the trajectory enters the interior of $R$ and stays there.
Then every limit point lies in $R$, so the projection of the set of limit points onto the first coordinate is contained in $[x_-, x_+]$, which contradicts the choice of $x_-$ and $x_+$ in the interior of $I$.
Thus the set of limit points is a single equilibrium, and the trajectory converges to it.
\end{proof}

\subsection{Proof of Theorem~\ref{thm:order}}\label{app:thm:order:proof}
\begin{proof}
For two players the result follows from \cref{thm:plane}, and \cref{sec:area:order} proves it when the Nash equilibrium is unique.
It remains to prove convergence for $n = 3$ and to construct the examples for $n \ge 4$.
We extend the best responses to all of $\R^3$ by evaluating them at the nearest point of the box of actions, which keeps them Lipschitz continuous and nondecreasing.
The vector field $F$ with $F_i(x) = a_i (b_i(x_{-i}) - x_i)$ then has unique trajectories, and the box is forward invariant.
The flow preserves the coordinatewise order.
For example, Picard iteration of \eqref{eq:average} starting from two ordered constant paths preserves the order at each iteration, first on short time intervals and then by continuation.

\paragraph{Periodic trajectories and trajectories with two ordered points.}
We first show that there is no nonconstant periodic trajectory, using the projection argument below.
On a periodic trajectory, suppose that the points at times $t_0$ and $t_0 + s$ with $s > 0$ are ordered, say $x(t_0) \le x(t_0 + s)$.
By order preservation, the sequence $x(t_0 + k s)$ for $k = 0, 1, 2, \ldots$ is nondecreasing.
Since the trajectory is periodic, this sequence returns arbitrarily close to $x(t_0)$, so it is constant and $x(t_0 + s) = x(t_0)$.
Thus distinct points of a periodic trajectory are never ordered, and the projection argument below shows that the projected trajectory is a nonconstant periodic trajectory of a planar vector field whose outward flux across every simple closed curve is negative.
This is impossible, as in the proof of \cref{thm:plane}.

Now consider a trajectory with two ordered points $x(t_0) \le x(t_0 + s)$ at different times.
As above, the sequence $x(t_0 + k s)$ is nondecreasing, and since it is bounded, it converges.
Its limit is a fixed point of the map that sends a profile to the point of its trajectory after time $s$.
This limit therefore lies on a periodic trajectory, which must be constant, so the limit is a Nash equilibrium.
By continuous dependence on the initial profile over the time interval $[0, s]$, the whole trajectory converges to this equilibrium.

\paragraph{The projection of a trajectory without ordered points.}
Consider a trajectory no two distinct points of which are ordered.
Let $P$ be the orthogonal projection onto the plane $H$ orthogonal to $\one = (1, 1, 1)$.
Two points with the same projection differ by a multiple of $\one$ and are therefore ordered, so $P$ is injective on the trajectory.
Thus every point of the trajectory can be written as $y + h(y) \one$, where $y$ is its projection and $h(y)$ is a real number.
For two such points $y + h(y) \one$ and $z + h(z) \one$, the fact that the first is not strictly greater than the second in all coordinates gives
\[
    h(y) - h(z) \le \max_i (z_i - y_i) .
\]
We extend $h$ to the whole plane by taking, at each $y \in H$, the infimum of $h(z) + \max_i (z_i - y_i)$ over the projections $z$ of points of the trajectory.
The extension satisfies the same inequality for all $y, z \in H$, since $\max_i (z_i - y_i)$ satisfies the triangle inequality, and hence it is Lipschitz continuous.
The projection of the trajectory is a trajectory of the planar vector field
\[
    G(y) = P F(y + h(y) \one), \qquad y \in H .
\]

\paragraph{The projected field has negative divergence.}
We show that the outward flux of $G$ across every rectifiable simple closed curve in $H$ is at most a fixed negative constant times the enclosed area.
Convolution with smooth kernels, applied to $h$ on the plane and to the extended best responses, preserves the displayed inequality and the monotonicity of the best responses, and the resulting smooth fields converge to $G$ uniformly on compact sets.
It therefore suffices to bound the divergence of the smooth fields.
Let $J = DF$, and let $v = \one / 3 - \nabla h$, where $\nabla h \in H$ is the gradient of $h$ on the plane.
Then $v^\top \one = 1$.
Moreover, for small $t > 0$, the displayed inequality with $y + t P e_i$ in place of $y$ and $y$ in place of $z$ gives $h(y + t P e_i) - h(y) \le t / 3$, so the directional derivative of $h$ in the direction $P e_i$ is at most $1/3$, and hence $v_i \ge 0$.
Differentiating $G$ gives the divergence
\[
    \tr\big[J (I - \one v^\top)\big] = -\sum_i a_i - v^\top J \one \le -\sum_i a_i + \max_i a_i < 0 ,
\]
since the diagonal entries of $J$ are $-a_i$ and its other entries are nonnegative, so that every entry of $J \one$ is at least $-\max_i a_i$.
Integrating over the region enclosed by a rectifiable simple closed curve and passing to the limit gives the claim.

\paragraph{Limit points of a trajectory without ordered points.}
The argument in the proof of \cref{thm:plane} that every limit point is an equilibrium applies to the projected trajectory, since it uses only an upper bound on the flux by a negative multiple of the enclosed area.
Thus $G$ vanishes at every limit point of the projected trajectory, so $F$ is parallel to $\one$ at every limit point $x^*$ of the original trajectory.
If $F(x^*) \ne 0$, a trajectory from $x^*$ that stays in the set of limit points moves in the direction $\pm \one$ for a short time, which gives two strictly ordered limit points.
Approximating them by points of the original trajectory gives two strictly ordered points of the trajectory, a contradiction.
Hence every limit point is a Nash equilibrium.

\paragraph{A single limit point.}
Any two distinct Nash equilibria $e$ and $e'$ are ordered.
Otherwise one of the signs of the differences $e_i - e'_i$, positive or negative, occurs for only one coordinate $i$, and the other two differences have the other sign or vanish.
Then $e_{-i}$ and $e'_{-i}$ are ordered in the opposite direction to $e_i$ and $e'_i$, which contradicts the monotonicity of $b_i$.
Moreover, distinct equilibria differ in at least two coordinates, since $e_i = b_i(e_{-i})$.
Thus the set of limit points, which is compact and connected, is totally ordered, and it has a smallest element $e^-$ and a largest element $e^+$.
If $e^- \ne e^+$, they are not strictly ordered in all coordinates, since otherwise points of the trajectory near them would be strictly ordered.
Hence they differ in exactly two coordinates, and the third coordinate has a common value $c$ on the whole set of limit points.
By connectedness, the set of limit points contains two equilibria that lie strictly between $e^-$ and $e^+$ in both varying coordinates and are strictly ordered in these coordinates.
Every point of the trajectory that lies strictly between $e^-$ and $e^+$ in both varying coordinates has third coordinate exactly $c$, since any other value would make it strictly ordered with $e^-$ or $e^+$, and hence with a nearby point of the trajectory.
Thus points of the trajectory near the two intermediate equilibria are ordered, a contradiction.
Hence the set of limit points is a single equilibrium, and the trajectory converges to it.

\paragraph{Four players.}
For $n = 4$, we prescribe a periodic path and then choose increasing best responses that make this path a trajectory, and at the end we choose the action intervals so that the path lies in their interior.
Along the path, the action toward which each player has to move, which we call her target, is determined by her action and her velocity.
These targets extend to increasing functions of the other players' actions only if, whenever the other players' actions at one point of the path are coordinatewise at most their actions at another point, her target is smaller at the first point.
For example, the path given by $f(t) = \cos t$ in the construction below violates this requirement, which is why we add small second and third harmonics to $f$.

Let
\[
    u = 1 / 256, \quad v = 1 / 16, \quad w = 1 / 16384, \qquad
    f(t) = \cos t - w \sin(3 t) + u \sin(2 t) + v \cos(2 t).
\]
Number the players from $0$ to $3$, and let $x_i(t) = f(\omega t - i \pi / 2)$, where $\omega \ge (2 / w) \max_i a_i$.
Since $\dot x_i = a_i (b_i - x_i)$, player $i$'s target at time $t$ must be $x_i(t) + \dot x_i(t) / a_i$.
Fix a player $i$.
From now on we parametrize the path by her phase $\omega t - i \pi / 2$, which we again denote by $t$.
The actions of the other three players, in cyclic order, and her target are then
\[
    Y(t) = \big(f(t - \pi / 2), f(t - \pi), f(t - 3 \pi / 2)\big), \qquad
    B(t) = f(t) + (\omega / a_i) f'(t).
\]

\paragraph{The ordering calculation.}
We show that whenever $Y$ at one phase is coordinatewise at most $Y$ at another phase, the target at the first phase is strictly smaller.
Write the two phases as $m - d$ and $m + d$ with $0 < d < \pi$, and divide all differences between the values at $m + d$ and at $m - d$ by $2 \sin d$.
We also include the limits $d \to 0$ and $d \to \pi$, which compare tangent vectors.
Equivalently, if the normalized difference of $Y$ is coordinatewise nonpositive, then the normalized difference of $B$ is strictly negative.
Let $c = \cos d$ and $D = 4 c^2 - 1$, and let
\[
    C = -\sin m - w D \cos(3 m), \quad G = \cos m + w D \sin(3 m), \quad
    E = 2 c \big[u \cos(2 m) - v \sin(2 m)\big] .
\]
Then the normalized difference of $f$ is $C + E$, and the normalized differences of the other players' actions are $(G - E, -C + E, -G - E)$.
The last three differences cannot all vanish, since that would give $C = G = E = 0$, and $|\sin m|$ and $|\cos m|$ cannot both be at most $3 w$.
With $d \to 0$, this shows that $Y$ has a nonzero tangent at every phase, and with $0 < d < \pi$, that $Y$ takes different values at phases that differ by less than a period.
Hence $Y$ is a smooth embedded closed curve.

The last three differences are nonpositive precisely when $C \ge E \ge |G|$.
Since $|G| \ge |\cos m| - 3 w$ and $E \le 2 u + 4 v |\cos m|$, this condition implies
\[
    (1 - 4 v) |\cos m| \le 2 u + 3 w, \qquad |\cos m| < 1 / 80, \qquad \sin m < 0 .
\]
Consequently $\sin(3 m) > 99 / 100$, $\cos(2 m) < -99 / 100$, and $|\sin(2 m)| \le 1 / 40$.
Then the bracket in the definition of $E$ is negative, so $E \ge 0$ forces $c \le 0$.
We obtain $0 \le E \le |c| / 80$ and $\partial_m E = 4 |c| \big[u \sin(2 m) + v \cos(2 m)\big] \le -|c| / 5$.
Therefore
\[
    \partial_m (C + E) = -G + 4 w D \sin(3 m) + \partial_m E
    \le -(1 / 5 - 1 / 80) |c| + 4 w D \sin(3 m) \le -2 w,
\]
where for the last inequality we use $D \le -3 / 4$ when $|c| \le 1 / 4$ and $D \le 3$ otherwise.
The normalized difference of the targets is $C + E + (\omega / a_i) \partial_m (C + E)$.
It is strictly negative, since $C + E < 2$ and $(\omega / a_i) \partial_m (C + E) \le -2 w \omega / a_i \le -4$ by the choice of $\omega$.
If $Y$ at $m + d$ is instead coordinatewise at least $Y$ at $m - d$, we exchange the two phases.
As $d \to \pi$, the normalized differences tend to the negative of the tangent vector at $m + \pi$.

\paragraph{Smooth increasing implementation.}
It remains to extend each target to a smooth function of the other players' actions that is strictly increasing in each of them.
We first prescribe its gradient along the curve.
Choose a smooth row vector $g(t)$ with positive entries such that $g(t) Y'(t) = B'(t)$.
At each phase such a vector exists.
If the nonzero entries of $Y'(t)$ all have the same sign, the limit $d \to 0$ of the ordering calculation shows that $B'(t)$ has the same sign.
If $Y'(t)$ has entries of both signs, the products $g Y'(t)$ over vectors $g$ with positive entries cover the whole real line.
A choice at one phase extends to a neighborhood by adjusting one coefficient whose tangent component is nonzero, and a smooth partition of unity combines the local choices.
In a small tubular neighborhood of the curve, let $t(y)$ be the phase of the nearest point on the curve.
The smooth function
\[
    L(y) = B(t(y)) + g(t(y)) \big[y - Y(t(y))\big]
\]
equals $B$ on the curve and has gradient $g$ there, so all its partial derivatives are strictly positive on a neighborhood of the curve.

We next extend $L$ from a thin closed tube around the curve to all of $\R^3$.
For some $\eta > 0$, the function $L_0 = L - \eta \sum_j y_j$ is strictly increasing on the tube, in the sense that $L_0(y) < L_0(z)$ whenever $y \le z$ are distinct points of the tube.
For nearby points this follows from the positive partial derivatives along the segment joining them, in the larger neighborhood.
For points at a fixed distance, it follows by compactness from the ordering calculation, after shrinking the tube.
There is also a finite $M$ such that
\[
    L_0(y) - L_0(z) \le M \sum_j (y_j - z_j)_+
\]
for all $y$ and $z$ in the tube.
For nearby points this follows from the partial derivatives of $L_0$ along the segment joining them, which are positive and at most $M$.
For points at a fixed distance, the right side is bounded away from zero whenever the left side is nonnegative, by compactness and the ordering calculation.
We extend $L_0$ to every point $z \in \R^3$ by $\sup_y \{L_0(y) - M \sum_j (y_j - z_j)_+\}$, where $y$ ranges over the tube, and then add back $\eta \sum_j z_j$.
This gives a Lipschitz extension of $L$ whose partial derivatives are at least $\eta$ almost everywhere.
Finally, we smooth this extension by convolution and blend it with $L$, using a smooth cutoff that equals one near the curve and whose support is a compact subset of the interior of the tube.
On the transition region the convolutions converge to $L$ in $C^1$, so a fine enough smoothing keeps all partial derivatives strictly positive.

Each target must lie in the action interval, which is not yet fixed, so we compose the targets with a bounded, smooth, strictly increasing function that equals the identity on the ranges of the targets along the curve.
Such a function is obtained by integrating a positive smooth function with integrable tails.
We choose a common action interval whose interior contains the path and the range of this function.
With the resulting targets $b_i$, we take $u_i = -x_i^2 / 2 + x_i b_i(x_{-i})$.
Each player's best response is then exactly her target, and every mixed partial derivative of $u_i$ with respect to her own action and an opponent's action is strictly positive.
The path is a periodic trajectory with period $2 \pi / \omega$.
Its four coordinates always sum to zero.
For more players, we therefore add players whose actions are identically zero on the orbit and whose targets are proportional to the sum of the other players' actions.
Before the final bounded composition, we add small positive multiples of the new players' actions to the targets of the original four players, so that all best responses are strictly increasing.
The targets of the added players vanish on the orbit and can be bounded in the same way.
\end{proof}

\subsection{Proof of Proposition~\ref{prop:area}}\label{app:area:curve}
\begin{proof}
By a linear change of coordinates, we may assume that the inner product in the proposition is the standard one.
Let $L$ be a common Lipschitz constant of the smooth fields, and hence also of $f$.
We write $|u \wedge v|$ for the area of the parallelogram spanned by two vectors $u$ and $v$.

\paragraph{An estimate for closed curves.}
We first show that every closed Lipschitz curve $\Gamma$ and every Lipschitz continuous vector field $g$ satisfy
\begin{equation}\label{eq:curve}
    \Big|\int_\Gamma g \cdot \dd x\Big|
    \le \frac{2 \operatorname{Lip}(g)}{\gamma} \int_\Gamma |f(x) \wedge \dd x| ,
\end{equation}
where $\operatorname{Lip}(g)$ is the Lipschitz constant of $g$.
The integrand on the right is the area of the parallelogram spanned by $f(x)$ and the line element of $\Gamma$, so the parts of $\Gamma$ that follow a trajectory do not contribute to it.

It suffices to prove \eqref{eq:curve} when $g$ and $\Gamma$ are smooth and $f$ is one of the smooth fields in the proposition.
Indeed, these fields converge to the original $f$ uniformly on $\Gamma$.
Convolution with a smooth kernel does not increase the Lipschitz constant of $g$, and applied to a parametrization of $\Gamma$, it gives smooth closed curves whose derivatives converge in $L^1$.

Let $\Phi_t$ be the flow of $f$, and consider the surface that $\Gamma$ sweeps out under this flow between times zero and $T$.
At the point $\Phi_t(\Gamma(s))$, the vectors $D \Phi_t \, \Gamma'(s)$ and $f(\Phi_t(\Gamma(s))) = D \Phi_t \, f(\Gamma(s))$ are tangent to it.
By the bound on \eqref{eq:area}, they span an area of at most $e^{-\gamma t} |f(\Gamma(s)) \wedge \Gamma'(s)|$.
By Stokes' theorem, the integrals of $g \cdot \dd x$ over $\Gamma$ and over $\Phi_T(\Gamma)$ differ by the integral of the exterior derivative of $g \cdot \dd x$ over this surface.
On two vectors $u$ and $v$, the absolute value of this exterior derivative is at most $\|Dg - Dg^\top\| \, |u \wedge v| \le 2 \operatorname{Lip}(g) |u \wedge v|$.
Since $\int_0^T e^{-\gamma t} \dd t \le 1 / \gamma$, the two integrals of $g \cdot \dd x$ differ by at most the right side of \eqref{eq:curve}.

It remains to show that the integral over $\Phi_T(\Gamma)$ tends to zero as $T \to \infty$.
The curve $\Gamma$ bounds a cone, so $\Phi_T(\Gamma)$ bounds the image of this cone under $\Phi_T$.
The area of this image is at most $e^{-\gamma T}$ times the area of the cone.
By Stokes' theorem, the integral over $\Phi_T(\Gamma)$ is therefore at most $2 \operatorname{Lip}(g) e^{-\gamma T}$ times the area of the cone.
This proves \eqref{eq:curve}.

\paragraph{Every limit point is stationary.}
Suppose that a bounded trajectory $x(t)$ has a limit point $p$ with $f(p) \ne 0$.
Choose two times, at least one unit apart, at which the trajectory is close to $p$, and close the piece of the trajectory between them by a straight segment.
We apply \eqref{eq:curve} with $g = f$ to the resulting closed curve.
On the trajectory $\dd x = f \dd t$, so the piece of the trajectory contributes $\int \|f\|^2 \dd t$ to the left side and nothing to the right side.
As the two points approach $p$, the contributions of the segment to both sides tend to zero.
The integral of $\|f\|^2$, however, is bounded away from zero, since $\|f\|$ stays close to $\|f(p)\| > 0$ for a short time after the first visit.
This contradicts \eqref{eq:curve}.

\paragraph{Convergence to a single point.}
Let $\Omega$ be the limit set of the trajectory, and let $d(x) = \dist(x, \Omega)$.
Since $f$ vanishes on $\Omega$, we have $\|f(x)\| \le L d(x)$.
If the trajectory reaches $\Omega$, it stays at the point that it reaches, by the uniqueness of trajectories.
Otherwise $d(x(t))$ is positive at all times and tends to zero.

We first bound the displacement during a time interval on which $d(x(t))$ is not much smaller than at the endpoints.
Let $u < v$ and $r > 0$ be such that $d(x(u)) \le r$, $d(x(v)) \le r$, and $d(x(t)) \ge r / 2$ for all $t \in [u, v]$.
We claim that
\begin{equation}\label{eq:area:cut}
    \|x(v) - x(u)\| \le \Big(2 + \frac{16 L}{\gamma}\Big) r .
\end{equation}
Let $e$ be the unit vector in the direction of $x(v) - x(u)$, and let $g(x) = \phi(d(x)) e$, where the function $\phi$ is zero on $[0, r / 4]$, one on $[r / 2, \infty)$, and linear in between.
Then $\operatorname{Lip}(g) \le 4 / r$.
Let $p$ and $q$ be points of $\Omega$ closest to $x(u)$ and $x(v)$, respectively.
We follow the trajectory from $x(u)$ to $x(v)$, then go along a straight segment to a much later piece of the trajectory that starts close to $q$ and ends close to $p$, follow this piece, and return to $x(u)$ along a second segment.
We choose the later piece so late that it stays within distance $r / 4$ of $\Omega$.

We apply \eqref{eq:curve} to this closed curve.
On the left side, the first piece of the trajectory contributes $\|x(v) - x(u)\|$, and the later piece contributes nothing, since $g$ vanishes on it.
The contribution of each segment is at most its length.
On the right side, only the two segments contribute.
The first segment connects two points of the closed ball of radius $r$ around $q$, so it lies in this ball, and hence $\|f\| \le L r$ on it.
The same holds for the second segment and the ball around $p$.
When the later piece starts sufficiently close to $q$ and ends sufficiently close to $p$, the total length of the two segments is at most $2 r + \eta$ for any prescribed $\eta > 0$.
Thus $\|x(v) - x(u)\| \le (2 r + \eta) (1 + 8 L / \gamma)$, and letting $\eta$ tend to zero gives \eqref{eq:area:cut}.

Now let $t_1 < t_2$ be two late times.
Choose an integer $k$ such that $2^{-k} < d(x(t))$ for all $t \in [t_1, t_2]$, and let $t_*$ be the first time after $t_1$ at which $d(x(t)) = 2^{-k}$.
This is also the first such time after $t_2$.
We divide the time from $t_1$ to $t_*$ as follows.
Let $2^{-j}$ be the largest integer power of two that is at most $d(x(t_1))$.
We first go to the first time at which $d(x(t)) = 2^{-j}$, then to the first time at which $d(x(t)) = 2^{-j - 1}$, and so on until $t_*$.
On each of these time intervals we can apply \eqref{eq:area:cut}, where $r$ is the value of $d(x(t))$ at its start.
These values add up to at most $3 d(x(t_1))$.
Hence the distance between $x(t_1)$ and $x(t_*)$ is at most a constant times $d(x(t_1))$, and similarly the distance between $x(t_2)$ and $x(t_*)$ is at most the same constant times $d(x(t_2))$.
Since $d(x(t)) \to 0$, the trajectory satisfies the Cauchy criterion, and it converges to a single point.
\end{proof}

\subsection{When Areas Do Not Shrink at a Uniform Rate}\label{app:area:circulation}

In the borderline cases of \cref{thm:aggregate,thm:influence}, areas need not shrink at a uniform rate, and \cref{prop:area} does not apply.
In these cases, however, the circulation of the vector field around a small parallelogram is at most a constant times the rate at which the parallelogram loses area.
The following lemma draws conclusions from such a bound.
It allows a positive definite matrix $M$ in front of the vector field.
For \cref{thm:aggregate} we take $M = I$, and for \cref{thm:influence} we take $M = \diag(1 / a_i)$.

\begin{lemma}\label[lemma]{lem:circulation}
Let $M$ and $P$ be positive definite matrices, and let $f$ be a locally uniform limit on $\R^d$ of smooth vector fields with a common Lipschitz constant.
Suppose that there is a constant $K > 0$ such that each of these smooth fields $g$ satisfies
\begin{equation}\label{eq:circulation}
    \big|u^\top \big(M Dg(x) - Dg(x)^\top M\big) v\big|
    \le -K \tr\big(U^\top P Dg(x) U\big)
\end{equation}
for all $x$ and all vectors $u$ and $v$ that are orthonormal in the inner product $\langle \cdot, \cdot \rangle_P$, where $U$ is the matrix with columns $u$ and $v$.
Let $x(t)$ be a bounded trajectory of $\dot x = f(x)$, and let $\Omega$ be its limit set.
Then $f$ vanishes on $\Omega$.
Moreover, for every $\kappa > 0$, the pieces of the trajectory after time $t$ on which $\dist(x, \Omega) \le \kappa \|f(x)\|$ have finite total length, and this length tends to zero as $t \to \infty$.
\end{lemma}

By \eqref{eq:area}, the right side of \eqref{eq:circulation} is $K$ times the rate at which the flow of $g$ reduces the area of the unit square spanned by $u$ and $v$.
In particular, no area grows.
The last statement of the lemma says that the trajectory can travel a long distance at late times only while its velocity is small compared to its distance from $\Omega$.

\begin{proof}
We first show that there is a constant $C$ such that for every closed Lipschitz curve $\Gamma$,
\begin{equation}\label{eq:circulation:curve}
    \Big|\int_\Gamma M f \cdot \dd x\Big| \le C \int_\Gamma |f(x) \wedge \dd x| .
\end{equation}
As in the proof of \cref{prop:area}, we may assume that $\Gamma$ is smooth and that $f$ is one of the smooth fields.
We measure areas in the inner product $\langle \cdot, \cdot \rangle_P$, which changes them by at most a constant factor.
Consider an area element that moves with the flow of $f$, and let $A(t)$ be its area at time $t$.
By \eqref{eq:area} and \eqref{eq:circulation}, the absolute value of the exterior derivative of $M f \cdot \dd x$ on this element is at most $-K \dot A(t)$.
Its integral over all times is therefore at most $K A(0)$.

We now proceed as in the proof of \eqref{eq:curve}.
The surface that $\Gamma$ sweeps out under the flow consists of the images of the area elements spanned by $f(x) \dd t$ and the line element of $\Gamma$.
Hence the absolute value of the exterior derivative integrates to at most $K \int_\Gamma |f(x) \wedge \dd x|$ over this surface, however long we follow the flow.
For a cone bounded by $\Gamma$, let $h(t)$ be the integral of the absolute value of the exterior derivative over the image of the cone at time $t$.
Then $\int_0^\infty h(t) \dd t$ is at most $K$ times the area of the cone, so $h(t)$ tends to zero along a sequence of times that tends to infinity.
By Stokes' theorem, the integral of $M f \cdot \dd x$ over the image of $\Gamma$ tends to zero along the same sequence.
Applying Stokes' theorem to the surface between $\Gamma$ and its images at these times gives \eqref{eq:circulation:curve}.

On a trajectory, $M f \cdot \dd x = f^\top M f \dd t$, which is at least a positive constant times $\|f\|^2 \dd t$, and $f \wedge \dd x = 0$.
The argument in the proof of \cref{prop:area} that every limit point is stationary therefore applies with \eqref{eq:circulation:curve} in place of \eqref{eq:curve}.
Hence $f$ vanishes on $\Omega$.

Let $d(t) = \dist(x(t), \Omega)$, and consider the piece of the trajectory from time $t$ to a much later time at which the trajectory is close to a point of $\Omega$ nearest to $x(t)$.
We close this piece by a straight segment.
Both the length of the segment and the largest value of $\|f\|$ on it are at most a constant times $d(t) + \eta$, where we can make $\eta > 0$ as small as we like by choosing the later time.
Applying \eqref{eq:circulation:curve} to this closed curve and letting $\eta$ tend to zero gives
\[
    H(t) = \int_t^\infty \|f(x(\tau))\|^2 \dd \tau \le C_0 \, d(t)^2
\]
for a constant $C_0$.
In particular, $H(t)$ is finite and tends to zero.
If $H$ vanishes at some time, the trajectory stops at this time.
Before that, at every time at which $d \le \kappa \|f(x)\|$, we have $\sqrt H \le \kappa \sqrt{C_0} \, \|f(x)\|$ and hence
\[
    \|f(x)\| \le \kappa \sqrt{C_0} \, \frac{\|f(x)\|^2}{\sqrt H}
    = -2 \kappa \sqrt{C_0} \, \ddt \sqrt H .
\]
Integrating over all these times after $t$ shows that the corresponding pieces of the trajectory have total length at most $2 \kappa \sqrt{C_0 H(t)}$, which tends to zero.
\end{proof}

\subsection{Limit Points with the Same Total Action}\label{app:total}

In several proofs for aggregative games, we first show that all limit points of a trajectory are equilibria with the same total action.
The following lemma then gives convergence to a single equilibrium.

\begin{lemma}\label[lemma]{lem:total}
For each player $i$, let $b_i : \R \to \R$ be a continuous function such that $s + b_i(s)$ is nondecreasing in $s$.
Let $x(t)$ be a bounded trajectory that satisfies $\dot x_i = a_i (b_i(s_i) - x_i)$ with $s_i = \sum_{j \ne i} x_j$ for all $i$ and almost every sufficiently large $t$.
Suppose that every limit point $x$ satisfies $x_i = b_i(s_i)$ for all $i$ and that all limit points have the same total action.
Then the trajectory converges.
\end{lemma}

\begin{proof}
Let $S_*$ be the total action at the limit points.
At a limit point, $s = S_* - x_i$ satisfies $s + b_i(s) = S_*$.
Since the left side is continuous and nondecreasing in $s$, the values of $x_i$ for which this holds form a closed interval, possibly a single point.
Choose a limit point $x^*$ with the largest number of coordinates in the interiors of their intervals, and let $\mathcal J$ be the set of these coordinates.
The other coordinates of $x^*$ are endpoints of their intervals.
Limit points close to $x^*$ also have the coordinates in $\mathcal J$ in the interiors of their intervals, so by the choice of $x^*$ they agree with $x^*$ in all other coordinates.

For $i \in \mathcal J$, the identity $b_i(s) = S_* - s$ holds on a neighborhood of $S_* - x_i^*$.
Hence while the trajectory is in a small ball around $x^*$, we have $\dot x_i / a_i = S_* - S$ for every $i \in \mathcal J$, where $S = \sum_i x_i$.
Suppose that the trajectory does not converge to $x^*$.
Since $x^*$ is a limit point, we can then choose the ball so small that at arbitrarily late times the trajectory is arbitrarily close to $x^*$ and leaves the ball afterward.
Consider the changes of the coordinates between such a time and the next exit from the ball, and pass to the limit along a subsequence.
The limiting exit point is a limit point of the trajectory, so it agrees with $x^*$ outside $\mathcal J$, and it has the same total action as $x^*$.
Thus the limiting changes of the coordinates outside $\mathcal J$ vanish, and the changes of all coordinates sum to zero.
On the other hand, the change of each coordinate $i \in \mathcal J$ is $a_i$ times a common number.
Hence all changes vanish, which contradicts the fact that the exit points lie on the boundary of the ball.
Therefore the trajectory converges to $x^*$.
\end{proof}

\subsection{Proof of Theorem~\ref{thm:aggregate}}\label{app:thm:aggregate:proof}
\begin{proof}
We rescale time so that all speeds equal one, and we decrease $\delta$ if necessary so that $\delta \le 2 / (n - 2)$.
We extend the best responses by constants outside the ranges of their arguments and smooth them by convolution, which preserves the bounds on their slopes.
Write $k_i = b_i'(s_i)$ for the slopes of the smoothed best responses, $w_i = 1 + k_i$, and $W = \sum_i w_i$.
The Jacobian of the vector field is then $J = k \one^\top - \diag(w_i)$.

\paragraph{The rate at which areas change.}
We choose the inner product so that the symmetric part of $P J$ is a diagonal matrix plus a rank-one term.
For $P = I + \one \one^\top$, the terms $k \one^\top$ and $\one k^\top$ cancel in the symmetric part, and
\begin{equation}\label{eq:aggregate:sym}
    \sym(P J) = (W - n - 1) \one \one^\top - \diag(w_i).
\end{equation}
Let $\Lambda = P^{-1/2} \sym(P J) P^{-1/2}$.
The largest value of the rate \eqref{eq:area} over all $U$ is the sum of the two largest eigenvalues of $\Lambda$, which is a convex function of the slopes.
We show that this sum is nonpositive on the box of slopes $-1 \le k_i \le 2 / (n - 2)$.
By convexity, it suffices to consider the vertices of this box, at which each $w_i$ equals $0$ or $h = n / (n - 2)$.
If at most $n - 2$ of the $w_i$ equal $h$, then $W \le n$, so $\sym(P J)$ is negative semidefinite and the sum is nonpositive.
Otherwise at least $n - 1$ of the $w_i$ equal $h$.
Every vector $z$ supported on these entries with $\one^\top z = 0$ satisfies $P z = z$ and $\sym(P J) z = -h z$.
Hence $-h$ is an eigenvalue of $\Lambda$ with multiplicity at least $n - 2$.
It is the smallest eigenvalue, since
\[
    \sym(P J) + h P = (W - n - 1 + h) \one \one^\top + \diag(h - w_i) \succeq 0 .
\]
Here $h - w_i \ge 0$, and $W \ge (n - 1) h$ gives $W - n - 1 + h \ge (n + 2) / (n - 2) > 0$.
The eigenvalues of $\Lambda$ sum to $\tr(P^{-1} \sym(P J)) = \tr J = -n$, and the $n - 2$ smallest of them equal $-h$, so the two largest sum to $-n + (n - 2) h = 0$.

At $k = 0$ the sum of the two largest eigenvalues is $-2$.
If the slopes are bounded away from $-1$, every allowed slope vector is a convex combination of zero and a point of the box, with a weight on zero that is bounded away from zero.
By convexity, the rate is then bounded above by a negative constant, and \cref{prop:area} gives convergence.

\paragraph{Slopes equal to $-1$.}
If the slopes can equal $-1$, we apply \cref{lem:circulation} with $M = I$ and the same matrix $P$.
Let $u$ and $v$ be orthonormal in the inner product with matrix $P$, and let $q = (\one^\top u)^2 + (\one^\top v)^2$ and $R_i = u_i^2 + v_i^2$.
By \eqref{eq:aggregate:sym}, the area spanned by $u$ and $v$ decreases at the rate
\[
    \sigma = (n + 1 - W) q + \sum_i w_i R_i .
\]
We first show that both $q$ and $\sum_i w_i R_i$ are at most a constant times $\sigma$.
Since $0 \le w_i \le h - \delta$, the vector $w$ is a convex combination of zero, with weight $\delta / h$, and a point of the box $[0, h]^n$.
The rate $\sigma$ is an affine function of $w$ that is nonnegative on this box and equals $(n + 1) q$ at $w = 0$.
Hence $\sigma \ge (n + 1) (\delta / h) q$, which bounds $q$.
Since $W$ is bounded, $\sum_i w_i R_i = \sigma + (W - n - 1) q$ is also at most a constant times $\sigma$.

It remains to bound the left side of \eqref{eq:circulation}.
Since $k = w - \one$, we have $J - J^\top = w \one^\top - \one w^\top$.
Applying the Cauchy--Schwarz inequality to the pairs $(u_i, v_i)$ and then to the sum over $i$ gives
\[
    |u^\top (J - J^\top) v|
    = \Big|\sum_i w_i \big(u_i \, \one^\top v - v_i \, \one^\top u\big)\Big|
    \le \sum_i w_i \sqrt{R_i q}
    \le \sqrt{W q \sum_i w_i R_i} .
\]
The right side is at most a constant times $\sigma$, so \cref{lem:circulation} applies.

\paragraph{Convergence to a single equilibrium.}
Let $\Omega$ be the limit set of the trajectory, which consists of equilibria by \cref{lem:circulation}.
If all of them have the same total action, the trajectory converges by \cref{lem:total}.
Suppose that they do not.
Since $\Omega$ is connected, the total actions of its points form a nondegenerate interval.

We first show that for each total in this interval, $\Omega$ contains exactly one equilibrium.
At an equilibrium with total $S$, we have $s_i + b_i(s_i) = S$ for every $i$.
The left side is nondecreasing in $s_i$.
Hence if we compare two equilibria whose totals differ by $\Delta S > 0$, every $s_i$ is strictly larger at the one with the larger total.
Since $\sum_i s_i = (n - 1) S$, these increases sum to $(n - 1) \Delta S$, so each of them is at most $(n - 1) \Delta S$.
If two points of $\Omega$ have the same total, we compare both of them with a third point of $\Omega$ whose total is arbitrarily close, and we conclude that they coincide.
Thus $s_i$ at the equilibrium in $\Omega$ with total $S$ is a strictly increasing function of $S$ with Lipschitz constant $n - 1$.
In other words, on the interval of values that this function takes, the difference quotients of $s_i + b_i(s_i)$ are at least $1 / (n - 1)$.

Now fix a compact nondegenerate interval in the interior of the interval of limiting totals.
Consider a late time at which the total $S$ of $x(t)$ lies in this compact interval.
Since $x(t)$ is close to $\Omega$, each $s_i$ lies in the interval on which we have just bounded the difference quotients.
Let $y$ be the point of $\Omega$ with total $S$.
Then $s_i + b_i(s_i) = S + \dot x_i$ at $x(t)$, whereas the same expression equals $S$ at $y$.
Hence the values of $s_i$ at $x(t)$ and $y$ differ by at most $(n - 1) |\dot x_i|$, and so do the values of $x_i = S - s_i$.
Thus $\dist(x, \Omega) \le (n - 1) \|\dot x\|$ at all these times, and by \cref{lem:circulation}, the corresponding pieces of the trajectory have finite total length.
However, the total action of the trajectory crosses the compact interval infinitely often, since it comes close to both ends of the interval of limiting totals infinitely often.
Each crossing has at least a fixed positive length, a contradiction.

\paragraph{Sharpness of the upper bound.}
Let $n - 1$ players choose actions in $[-1, 1]$, and let the target of each of them be $K s_i$ clipped to $[-1, 1]$, where $K = 2 / (n - 2)$.
Let the last player choose an action in $[-(n - 1), n - 1]$ with target $-s_n / 2$.
Each player's utility is minus the squared distance to her unclipped target, so her best response is the clipped target.
At an equilibrium, the first $n - 1$ actions coincide, since their best responses are the same increasing function of the sum of the other players' actions.
If their common action is $u$, the last player's action is $-(n - 1) u / 2$, so the unclipped target of the first players is $(n - 3) u / (n - 2)$, and the unique equilibrium is zero.
Consider the plane on which the first $n - 1$ actions all equal $u$ and the last action is $v$.
Since the speeds are equal, this plane is invariant, and where no target is clipped, in particular near the origin, the dynamics on it are $\dot u = u + K v$ and $\dot v = -(n - 1) u / 2 - v$.
This linear system has trace zero and determinant $1 / (n - 2) > 0$, so its small nonzero solutions are periodic, and all targets along them are in the interior.
\end{proof}

\subsection{Proof of Theorem~\ref{thm:influence}}\label{app:influence}
\begin{proof}
We first show that areas shrink at a uniform rate unless the graph is a cycle and $\rho(C_{-j}) = 1$ for every $j$.
In this remaining case, we prove convergence with \cref{lem:circulation}.
Finally, we construct a periodic trajectory when $\rho(C_{-j}) > 1$ for some $j$.

\paragraph{Area contraction.}
We extend the best responses to all real arguments by evaluating them at the nearest feasible actions, and we smooth them by convolution.
Both operations preserve \eqref{eq:area:graph}.
Let $B$ be the matrix of the partial derivatives of the smoothed best responses, so that $B_{ii} = 0$ and $|B_{ij}| \le C_{ij}$, and let $T = \diag(a_i)$.
The Jacobian of the vector field is then $T (B - I)$.
For two solutions $u$ and $v$ of the linearized dynamics, let $Y = u v^\top - v u^\top$, as in \cref{sec:area:graph}, and let $Y_j$ be the $j$th column of $Y$.
Differentiating $Y$ gives
\begin{equation}\label{eq:influence:loss}
    -\frac12 \ddt \sum_{i < j} \frac{Y_{ij}^2}{a_i a_j}
    = \sum_j \frac{1}{a_j} Y_j^\top (I - B) Y_j
    \ge \sum_j \frac{1}{a_j} |Y_j|^\top (I - C) |Y_j| ,
\end{equation}
where we take absolute values entry by entry.
The sum on the left is the square of the area spanned by $u$ and $v$ in the inner product with matrix $T^{-1}$.
Since $Y_{jj} = 0$, the $j$th term on the right involves only the matrix $C_{-j}$.
This matrix is symmetric with spectral radius at most one, so the right side is nonnegative.
If the middle expression is positive for every $Y \ne 0$ and every allowed $B$, then by compactness areas shrink at a uniform rate, and \cref{prop:area} gives convergence.
This is the case, for example, if $\rho(C_{-j}) < 1$ for every $j$.

\paragraph{When areas can stay constant.}
Suppose now that the middle expression in \eqref{eq:influence:loss} vanishes for some $Y \ne 0$.
We show that the graph is then a cycle, that $\rho(C_{-j}) = 1$ for every $j$, and that $B$ is symmetric.
All terms on the right side vanish.
Since the matrices $I - C_{-j}$ are positive semidefinite, it follows that
\begin{equation}\label{eq:influence:null}
    |Y_{ij}| = \sum_{k \ne j} C_{ik} |Y_{kj}| \qquad (i \ne j).
\end{equation}

Let $r_i = (u_i, v_i) \in \R^2$, so that $Y_{ij} = \det(r_i, r_j)$.
Since $Y \ne 0$, these vectors span the plane.
We first show that no two of them are parallel.
If $r_i = 0$, then by \eqref{eq:influence:null}, for every neighbor $k$ of $i$, the vector $r_k$ is parallel to all the other vectors, so $r_k = 0$.
Since the graph is connected, all the vectors would then vanish, a contradiction.
Suppose next that $r_i$ and $r_j$ are parallel for some $i \ne j$, so that $Y_{ij} = 0$.
By \eqref{eq:influence:null}, the vectors of all neighbors of $i$ are then parallel to $r_j$, and by symmetry the vectors of all neighbors of $j$ are parallel to $r_i$.
Repeating this argument along the edges of the graph shows that all the vectors are parallel, again a contradiction.

Thus $Y_{ij} \ne 0$ for all $i \ne j$.
By \eqref{eq:influence:null}, the positive vector with entries $|Y_{ij}|$ for $i \ne j$ is an eigenvector of $C_{-j}$ with eigenvalue one, so $\rho(C_{-j}) = 1$ for every $j$.
Moreover, $j$ cannot be the only neighbor of $i$, since the right side of \eqref{eq:influence:null} would then be zero.
Hence every vertex has at least two neighbors.

The inequality in \eqref{eq:influence:loss} also holds with equality.
For every edge $i k$, this requires
\[
    B_{ik} = B_{ki} = C_{ik} \operatorname{sign}(Y_{ij} Y_{kj}) \qquad \text{for all } j \ne i, k .
\]
In particular, $B$ is symmetric.
Moreover, $\det(r_i, r_j) \det(r_k, r_j)$ has the same sign for all $j \ne i, k$.
The lines spanned by $r_i$ and $r_k$ divide the other lines through the origin into two intervals, and the sign of this product is different for vectors $r_j$ in the two intervals.
Hence the lines spanned by all the other vectors lie in the same interval, i.e., the lines of $r_i$ and $r_k$ are adjacent in the cyclic order of the $n$ lines.
Each vertex is therefore joined at most to the two vertices whose lines are adjacent to its own.
Since every vertex has at least two neighbors, the graph is a cycle.

We assume from now on that the graph is a cycle and that $\rho(C_{-j}) = 1$ for every $j$, since otherwise areas shrink at a uniform rate.

\paragraph{A bound on the circulation.}
We verify the condition of \cref{lem:circulation} for $M = P = T^{-1}$.
Since the Jacobian of the vector field is $T (B - I)$, we need a constant $K_0$ such that
\[
    |u^\top (B - B^\top) v| \le K_0 \big[u^\top (I - B) u + v^\top (I - B) v\big]
\]
for all $u$ and $v$ that are orthonormal in the inner product with matrix $T^{-1}$ and all matrices $B$ with $B_{ii} = 0$ and $|B_{ij}| \le C_{ij}$.
For such $u$ and $v$, the bracket equals the middle expression in \eqref{eq:influence:loss}.
It is therefore nonnegative, and by the previous step it can vanish only if $B$ is symmetric.
For fixed $u$ and $v$, the left side is a convex function of $B$, and the right side is an affine function of $B$.
It thus suffices to prove the inequality for the finitely many vertices $B$ of the box of allowed matrices.
If such a vertex is a symmetric matrix, the left side vanishes.
Otherwise the bracket is positive for all $u$ and $v$, so by compactness it is bounded away from zero, and the inequality holds for a sufficiently large $K_0$.

Let $\Omega$ be the limit set of a trajectory, let $f$ be the vector field, and write $d(t) = \dist(x(t), \Omega)$.
By \cref{lem:circulation}, $\Omega$ consists of equilibria.
The lemma also bounds the length of the pieces of the trajectory on which $d$ is at most a given multiple of $\|f(x)\|$.
It remains to show that the trajectory cannot keep moving between different points of $\Omega$ at the other times, when its velocity is small compared to $d$.

\paragraph{Profiles that share a coordinate with an equilibrium.}
Suppose first that a profile $x$ shares two coordinates with an equilibrium $y$.
Since $y_i = b_i(y_{-i})$, the bound~\eqref{eq:area:graph} gives $|x - y| \le C |x - y| + T^{-1} |f(x)|$, where we again take absolute values entry by entry.
Deleting two rows and columns from $C$ gives a matrix with spectral radius less than one by the Perron--Frobenius theorem, since each matrix $C_{-j}$ is irreducible with spectral radius one.
We can therefore solve this inequality for the remaining coordinates of $|x - y|$, and we obtain $\|x - y\| \le K \|f(x)\|$ for a constant $K$ that depends only on the game and the speeds.
Fix this constant.
At times when $d > K \|f(x)\|$, the profile $x(t)$ thus shares at most one coordinate with each point of $\Omega$.

Suppose now that $x = x(t)$ shares exactly one coordinate $k$ with a point $y \in \Omega$.
For $i \ne k$, let $\sigma_i$ be the sign of $x_i - y_i$, and let $p^k$ be a positive eigenvector of $C_{-k}$ with eigenvalue one.
Since $\sigma_i \dot x_i / a_i \le |b_i(x_{-i}) - b_i(y_{-i})| - |x_i - y_i|$, the bound~\eqref{eq:area:graph} gives
\begin{equation}\label{eq:influence:fixed}
    \sum_{i \ne k} \frac{p^k_i \sigma_i}{a_i} \dot x_i
    \le (p^k)^\top (C_{-k} - I) |x_{-k} - y_{-k}| = 0 .
\end{equation}
Thus a linear combination of the other coordinates is nonincreasing at this time.
To bound how far the trajectory moves during a time interval, we need the same index $k$ and the same signs $\sigma_i$ during the whole interval, although the equilibrium $y$ may change with time.

\paragraph{Fixing the index and the signs.}
Let $[t_0, t_1]$ be a time interval on which $d > K \|f(x)\|$, and let $I$ be a set that contains all players or all players but one.
Suppose that there are signs $w_i$ for $i \in I$ and points $y^-, y^+ \in \Omega$ with
\begin{equation}\label{eq:influence:bracket}
    w_i y^-_i < w_i x_i(t) < w_i y^+_i \qquad \text{for all } i \in I \text{ and } t \in [t_0, t_1].
\end{equation}
We claim that there are an index $k \in I$ and signs $\sigma_i$ for $i \ne k$, with $\sigma_i = w_i$ for $i \in I \setminus \{k\}$, such that for every $t \in [t_0, t_1]$ there is a point $y \in \Omega$ with
\begin{equation}\label{eq:influence:type}
    y_k = x_k(t) \quad\text{and}\quad \operatorname{sign}(x_i(t) - y_i) = \sigma_i \ \text{ for all } i \ne k .
\end{equation}

The idea is as follows.
Fix $t$, and let a point $y$ move through the connected set $\Omega$ from $y^-$ to $y^+$.
At the start $w_i y_i < w_i x_i(t)$ for all $i \in I$, and at the end all these inequalities fail.
Whenever $y$ leaves or enters the set on which all of them hold, one coordinate $y_k$ crosses $x_k(t)$, and no other coordinate can do so at the same point.
For each index $k$ and each choice of the signs $\sigma_i$, we count how often $y$ leaves this set through such a crossing, minus how often it enters it.
These numbers add up to one, and we show that they do not change with $t$.

We now make this precise.
By compactness, there is $\delta_0 > 0$ such that for all $t \in [t_0, t_1]$ and $y \in \Omega$, at most one coordinate of $x(t) - y$ has absolute value at most $4 \delta_0$.
Let $0 < \delta < \delta_0$.
Since $\Omega$ is connected, there is a finite sequence of points of $\Omega$ that starts at $y^-$ and ends at $y^+$, such that the distance between successive points is at most $\delta$.
For a point $y$ of the sequence, let $\chi(y, t) = 1$ if $w_i y_i \le w_i x_i(t)$ for all $i \in I$, and let $\chi(y, t) = 0$ otherwise.
If successive points $y$ and $y'$ satisfy $\chi(y, t) \ne \chi(y', t)$, we say that they form a crossing at time $t$, and we give this crossing the value $\chi(y, t) - \chi(y', t)$.
Then there is an index $k \in I$ for which $x_k(t)$ lies between $y_k$ and $y'_k$, so both of them are within $\delta$ of $x_k(t)$.
By the choice of $\delta_0$, all other coordinates of $x(t) - y$ and $x(t) - y'$ have absolute value greater than $4 \delta_0$, so they have the same signs $\sigma_i$ at both points.
We call $(k, \sigma)$ the type of the crossing.
Since one of the two points has $\chi = 1$, we have $\sigma_i = w_i$ for $i \in I \setminus \{k\}$.

For each type, consider the sum of the values of all crossings of this type at time $t$.
We show that this sum does not depend on $t$.
As long as two successive points form a crossing, its type stays the same, since the coordinates of $x(t) - y$ other than the $k$th stay away from zero.
Suppose therefore that $\chi(y, \cdot)$ changes near a time $t'$ for some point $y$ of the sequence.
By \eqref{eq:influence:bracket}, $y$ is neither the first nor the last point of the sequence.
There is an index $k \in I$ with $y_k = x_k(t')$, and all other coordinates of $x(t') - y$ have absolute value greater than $4 \delta_0$.
At times close to $t'$, every crossing that $y$ forms with the previous or the next point of the sequence therefore has the same type, given by $k$ and the signs of the other coordinates of $x(t') - y$.
The sum for this type contains $\chi(y, t)$ with a positive sign from the next point and with a negative sign from the previous point, so the change of $\chi(y, t)$ cancels.
Hence every one of the sums is locally constant in $t$, and thus constant on $[t_0, t_1]$.

At every time, the values of all crossings add up to $\chi(y^-, t) - \chi(y^+, t) = 1$, so some type has a nonzero sum.
Crossings of this type then exist at every time in $[t_0, t_1]$.
Now let $\delta$ tend to zero.
Since there are only finitely many types, we can choose a sequence of values of $\delta$ for which the same type $(k, \sigma)$ occurs.
For each $t$, a limit point $y \in \Omega$ of the corresponding crossings satisfies \eqref{eq:influence:type}, since all coordinates of $x(t) - y$ except the $k$th have absolute value at least $4 \delta_0$.
This proves the claim.
By \eqref{eq:influence:fixed}, the linear combination $\sum_{i \ne k} (p^k_i \sigma_i / a_i) x_i$ is then nonincreasing on the whole interval $[t_0, t_1]$.

\paragraph{Displacement near a limit point.}
Suppose that $\Omega$ contains more than one point.
We show that there are a point $q \in \Omega$ and a constant $C_1$ with the following property.
If the trajectory stays in a sufficiently small ball around $q$ during a time interval $[t_0, t_1]$ on which $d > K \|f(x)\|$, then
\begin{equation}\label{eq:influence:patch}
    \|x(t_1) - x(t_0)\| \le C_1 (d(t_0) + d(t_1)) .
\end{equation}
Let $y$ and $z$ be points of $\Omega$ nearest to $x(t_0)$ and $x(t_1)$, respectively.
We want to apply the previous step with signs $w_i$ that agree with the signs of $z_i - y_i$.
We therefore choose $q$ such that \eqref{eq:influence:bracket} holds near $q$ for these signs.

Suppose first that no coordinate is constant on a nonempty relatively open subset of $\Omega$.
For $y \in \Omega$, let $D(y)$ be the set of all sign vectors $w \in \{-1, 1\}^n$ for which some $z \in \Omega$ satisfies $\operatorname{sign}(z_i - y_i) = w_i$ for all $i$.
For each $w$, the set of all $y$ with $w \in D(y)$ is relatively open, so its relative boundary is closed and has empty relative interior.
Since there are finitely many sign vectors, there is a nonempty relatively open subset $V$ of $\Omega$ on which $D(y)$ is the same set $D$ for all $y$.
Let $y$ and $z$ be two different points of $V$.
By assumption, we can approximate $z$ by points $z' \in V$ that differ from $y$ in every coordinate.
For $z'$ close to $z$, the sign vector $w$ of $z' - y$ agrees with the signs of all nonzero coordinates of $z - y$.
Moreover, $w \in D(y) = D$ and $-w \in D(z') = D$.
Now take any $q \in V$.
For each $w$ with $w \in D$ and $-w \in D$, there are points $y^-, y^+ \in \Omega$ such that $y^+ - q$ has the signs $w$ and $y^- - q$ has the signs $-w$.
Hence \eqref{eq:influence:bracket} holds with $I$ the set of all players while $x(t)$ is in a sufficiently small ball around $q$.

Suppose next that some coordinate $j$ is constant on a nonempty relatively open subset $V$ of $\Omega$.
For $y, z \in V$, the bound~\eqref{eq:area:graph} gives $|z - y|_{-j} \le C_{-j} |z - y|_{-j}$, where the subscript means that we omit coordinate $j$.
Multiplying by the positive vector $p^j$ shows that equality holds, so $|z - y|_{-j}$ is a multiple of $p^j$.
After dividing each coordinate $i \ne j$ by $p^j_i$, any two coordinates therefore have the same distances between points of $V$, so they agree on $V$ up to sign and translation.
Thus $V$ lies on a line, along which every coordinate except the $j$th varies.
Since $\Omega$ is connected and has more than one point, $V$ contains three different points.
We take $q$ to be the one in the middle, and we use the other two as $y^-$ and $y^+$, in either order.
Then \eqref{eq:influence:bracket} holds for both directions of the line with $I$ the set of all players except $j$, while $x(t)$ is in a sufficiently small ball around $q$.

In both cases, we choose the ball so small that the points of $\Omega$ nearest to its points lie in $V$.
Let $y$ and $z$ again be points of $\Omega$ nearest to $x(t_0)$ and $x(t_1)$.
If $y = z$, then \eqref{eq:influence:patch} holds with $C_1 = 1$.
Otherwise we have found signs $w_i$ for which \eqref{eq:influence:bracket} holds and which agree with the signs of all nonzero differences $z_i - y_i$ with $i \in I$.
Let $k$ and $\sigma$ be the index and the signs in \eqref{eq:influence:type}.
Replacing $x(t_0)$ by $y$ and $x(t_1)$ by $z$ changes the linear combination there by at most a constant times $d(t_0) + d(t_1)$.
Since it is nonincreasing,
\[
    \sum_{i \ne k} \frac{p^k_i}{a_i} |z_i - y_i|
    = \sum_{i \ne k} \frac{p^k_i \sigma_i}{a_i} (z_i - y_i)
    \le C_2 (d(t_0) + d(t_1))
\]
for a constant $C_2$.
The equality holds because $\sigma_i = w_i$ for $i \in I \setminus \{k\}$, and because $z_j = y_j$ for the player $j$ who is not in $I$ in the second case.
By \eqref{eq:area:graph}, $|z_k - y_k|$ is at most a constant times the sum of the other differences.
Hence $\|z - y\|$ is at most a constant times $d(t_0) + d(t_1)$, which proves \eqref{eq:influence:patch}.

\paragraph{Convergence to a single equilibrium.}
We now derive a contradiction from the assumption that $\Omega$ contains more than one point.
Take a ball around the point $q$ of the previous step that is sufficiently small and does not contain all of $\Omega$, and let $[t_0, t_1]$ be any time interval during which the trajectory stays in this ball.
Let $\ell(t_0)$ be the total length of the pieces of the trajectory after time $t_0$ on which $d \le 2 K \|f(x)\|$.
By \cref{lem:circulation}, $\ell(t_0)$ tends to zero as $t_0 \to \infty$.

Consider the maximal subintervals of $[t_0, t_1]$ on which $d > K \|f(x)\|$, and among them those that contain a time with $d > 2 K \|f(x)\|$.
On the rest of $[t_0, t_1]$ we have $d \le 2 K \|f(x)\|$, so the displacements there add up to at most $\ell(t_0)$.
On each of the chosen subintervals, the displacement is bounded by \eqref{eq:influence:patch}, which extends to the endpoints of the subinterval by continuity.
We therefore need to bound the sum of $d(s)$ over all endpoints $s$ of the chosen subintervals.
If such an endpoint $s$ is not $t_0$ or $t_1$, then $d(s) = K \|f(x(s))\|$, so $d - 2 K \|f(x)\|$ equals $-d(s)$ at time $s$.
This function is Lipschitz continuous in the position $x$, and it is zero at some time in the subinterval.
Between $s$ and the nearest such time, the trajectory travels a distance of at least a constant times $d(s)$, and $d \le 2 K \|f(x)\|$ in the meantime.
These pieces of the trajectory do not overlap for different endpoints.
Hence the sum of $d(s)$ over all endpoints other than $t_0$ and $t_1$ is at most a constant times $\ell(t_0)$, and altogether
\[
    \|x(t_1) - x(t_0)\| \le C_3 (d(t_0) + d(t_1) + \ell(t_0))
\]
for a constant $C_3$.

The right side tends to zero as $t_0 \to \infty$, uniformly in $t_1$.
On the other hand, both $q$ and some point outside the ball are limit points.
Hence at arbitrarily late times the trajectory moves from a point close to $q$ to the boundary of the ball while staying in the ball, a contradiction.
Thus $\Omega$ is a single equilibrium, and the trajectory converges to it.

\paragraph{A periodic trajectory when the condition fails.}
Choose a player $j$ with $\rho(C_{-j}) > 1$.
Then the block of $C_{-j}$ for some connected component of the graph without vertex $j$ has spectral radius $\lambda > 1$.
Let $B$ be this block divided by $\lambda$, and let $p$ be the positive vector with $B p = p$ and $\|p\| = 1$.
Since the original graph is connected, some player in this component is a neighbor of player $j$, and we let $e$ be the coordinate vector of this neighbor.

All action intervals are $[-1, 1]$.
Let $x$ be the vector of the actions in the component, and let $y$ be the action of player $j$.
The players in the component have unit speed and the targets $(1 + \theta) B x + \delta y e$, whereas player $j$ has speed $r > 0$ and the target $-\delta e^\top x$.
All other players have unit speed and target zero.
Each utility is minus the squared distance to the player's target, so her best response is her target clipped to $[-1, 1]$.
We fix $\delta \in (0, 1)$ smaller than the bound $C_{ij}$ for player $j$ and the chosen neighbor $i$, and we consider $\theta$ with $0 < 1 + \theta < \lambda$.
The best responses then satisfy \eqref{eq:area:graph}.

Near the origin no target is clipped, so $x$ and $y$ follow a linear system with matrix
\[
    \begin{pmatrix}
        (1 + \theta) B - I & \delta e \\
        -r \delta e^\top & -r
    \end{pmatrix} .
\]
For $r = \theta = 0$, zero is a double eigenvalue, and all other eigenvalues are negative.
For $r$ and $\theta$ close to zero, two eigenvalues are therefore close to zero, and the others stay away from it.
By the implicit function theorem, applied to the corresponding factorization of the characteristic polynomial, the sum and the product of these two eigenvalues are smooth functions of $r$ and $\theta$.
For $r = 0$ the two eigenvalues are $\theta$ and zero, so their sum is $\theta$.
Hence for every small $r$ there is $\theta = \theta(r) = O(r)$ for which the sum is zero.

We now compute the product of the two eigenvalues for this choice of $\theta$.
Expanding along the last row shows that the determinant of the negative of the matrix is
\[
    r \det(I - (1 + \theta) B) + r \delta^2 e^\top \operatorname{adj}(I - (1 + \theta) B) e
    = r \delta^2 (e^\top p)^2 \pi_0 + o(r) ,
\]
where $\pi_0 > 0$ is the product of the nonzero eigenvalues of $I - B$.
Here we use that $\det(I - (1 + \theta) B) = O(r)$ and that $\operatorname{adj}(I - B) = \pi_0 p p^\top$.
Dividing by the product of the other eigenvalues of the negative of the matrix, which tends to $\pi_0$, shows that the product of the two eigenvalues close to zero is $r \delta^2 (e^\top p)^2 + o(r)$.
For small $r > 0$ this is positive.
Since the sum is zero, the two eigenvalues are purely imaginary, and there are small nonconstant periodic trajectories along which no target is clipped.

It remains to show that the origin is the only equilibrium.
At an equilibrium, $|\delta e^\top x| < 1$, so player $j$'s target is not clipped and $y = -\delta e^\top x$.
Hence $x$ is the point of $[-1, 1]^m$ closest to $x - Q x$, where $m$ is the number of players in the component and $Q = I - (1 + \theta) B + \delta^2 e e^\top$.
The optimality condition for this closest point, evaluated at the origin, gives $x^\top Q x \le 0$.
For $\theta = 0$, the matrix $Q$ is positive definite, since $I - B$ is positive semidefinite, its kernel is spanned by $p$, and $e^\top p > 0$.
This remains true for small $\theta$, so $x = 0$ and $y = 0$.
\end{proof}

\subsection{Proof of Theorem~\ref{thm:public}}\label{app:thm:public:proof}
\begin{proof}
Let $\rho_n = \sqrt{\lfloor (n - 1)^2 / 4 \rfloor}$, and let $W$ be the matrix with entries $w_{ij}$ off the diagonal and zeros on it.
We extend the best responses by constants outside the feasible ranges of their arguments and smooth them by convolution in their scalar argument $s_i$.
The Jacobians of the resulting vector fields have the form
\[
    J = -T (I + C), \qquad T = \diag(a_i), \quad C = \diag(d_i) W, \quad 0 \le d_i \le 1 ,
\]
where $d_i = -b_i'(s_i)$ as in \cref{sec:area:public}, so $C$ is the matrix $D W$ there.
For two solutions $u$ and $v$ of the linearized dynamics, let $Y = u v^\top - v u^\top$, with columns $Y_j$.
Since $\dot Y = J Y + Y J^\top$, differentiating the squared area of the parallelogram spanned by $u$ and $v$ in the inner product with matrix $T^{-1}$ gives
\begin{equation}\label{eq:anet:U22}
    -\frac12 \ddt \sum_{i < j} \frac{Y_{ij}^2}{a_i a_j}
    = \sum_j a_j^{-1} Y_j^\top (I + C) Y_j .
\end{equation}

\paragraph{The bound for arbitrary speeds.}
The column $Y_j$ has a zero in coordinate $j$, so it has at most $n - 1$ nonzero entries.
As explained in \cref{sec:area:public}, only the products of entries of opposite signs can make $-Y_j^\top C Y_j$ positive, and
\[
    -Y_j^\top C Y_j
    \le 2 c \|(Y_j)_+\|_1 \|(Y_j)_-\|_1
    \le c \rho_n \|Y_j\|^2 ,
\]
since the product of the numbers of positive and negative entries is at most $\rho_n^2$.
Thus \eqref{eq:anet:U22} is nonnegative if $c \le 1 / \rho_n$, and it is at least a positive constant times the squared area if $c < 1 / \rho_n$.
Suppose that $c = 1 / \rho_n$.
For a nonzero column, equality requires all other entries of the column to be nonzero, and $C_{ik}$ to equal $c$ if $Y_{ij} Y_{kj} < 0$ and zero if $Y_{ij} Y_{kj} > 0$.
For a nonzero matrix $Y$ of the form $u v^\top - v u^\top$, equality in all columns therefore requires all off-diagonal entries of $Y$ to be nonzero.
Indeed, since $Y$ is skew-symmetric, a zero column forces the corresponding row to vanish, so every nonzero column would contain a zero off-diagonal entry.
For $n \ge 4$, equality in all columns is impossible.
To see this, let $\pi_1 = Y_{12} Y_{34}$, $\pi_2 = Y_{13} Y_{24}$, and $\pi_3 = Y_{14} Y_{23}$.
For example, the condition on $C_{12}$ in columns $3$ and $4$ forces $Y_{13} Y_{23}$ and $Y_{14} Y_{24}$ to have the same sign, i.e., $\pi_2 \pi_3 > 0$.
Similarly, the conditions on $C_{13}$ and $C_{14}$ give $\pi_1 \pi_3 < 0$ and $\pi_1 \pi_2 > 0$, a contradiction.
For $n = 3$, equality requires all off-diagonal entries of $C$ to be one, and we treat this case below.
If equality is excluded, compactness of the set of pairs of orthonormal vectors and of the possible matrices $C$ gives a positive lower bound on \eqref{eq:anet:U22} relative to the squared area.

\paragraph{The bound for equal speeds.}
Without the speed weights,
\begin{equation}\label{eq:anet:U23}
    -\sum_j Y_j^\top C Y_j \le (c n / 3) \sum_j \|Y_j\|^2 .
\end{equation}
If $Y = u v^\top - v u^\top$ is nonzero, then $Y Y^\top = \mu P$ for some $\mu > 0$, where $P$ is the orthogonal projection onto the span of $u$ and $v$.
Since $\tr P = 2$, it suffices to show that $-\tr(P C) \le 2 c n / 3$.
Since $P$ is an orthogonal projection of rank two, $\tr(P C)$ is at least the sum of the two smallest eigenvalues of the symmetric part of $C$.
The entries of this symmetric matrix lie in $[0, c]$, so the sum is at least $-2 c n / 3$ by Tang's estimate~\cite[Theorem~1.3]{tang2026sum}.
To identify the cases of equality, we prove the bound on $-\tr(P C)$ directly.
Write $P = V V^\top$, where $V$ has two orthonormal columns and rows $v_i \in \R^2$.
Then
\[
    -\tr(P C)
    \le c \sum_{i, j} (-v_i \cdot v_j)_+
    = \tfrac c2 \Big(\sum_{i, j} |v_i \cdot v_j| - \Big\|\sum_i v_i\Big\|^2\Big)
    \le 2 c n / 3 ,
\]
where the last step is~\cite[Lemma~5(a)]{bukh2020nearly} applied to the uniform distribution on the vectors $\sqrt{n / 2}\, v_i$, whose second moment matrix is $I / 2$.
For a probability distribution on $\R^2$ with second moment matrix $I / 2$, this lemma states that the expected absolute inner product of two independent samples is at most $2 / 3$, with equality exactly when there are three lines at angles $\pi / 3$ such that the distribution gives total probability $1 / 3$ to two opposite points on each line.
The second moment matrix then forces these points to be unit vectors.
Hence at equality all rows have the same nonzero length, their sum is zero, and their directions, up to sign, are equally distributed among three lines at angles $\pi / 3$.
Thus $3$ divides $n$.
No two rows are orthogonal, and every row has a negative inner product with some other row, since the rows sum to zero.
It follows that $d_i = 1$ for all $i$, and that $C = W$ is symmetric, with entries $c$ exactly where the inner product of the corresponding rows is negative and zero elsewhere.

\paragraph{Convergence when the area estimate is strict.}
Suppose first that \eqref{eq:anet:U22} gives a uniform rate at which areas shrink.
Applying \cref{prop:area} in the inner product with matrix $T^{-1}$ gives convergence to a single equilibrium.

\paragraph{The cases of equality.}
In the case of equality in \eqref{eq:anet:U23} at $c = 3 / n$, in which $C = W$ is symmetric, we have $W V = -V$.
Indeed, since $w_{ij} = c$ exactly when $v_i \cdot v_j < 0$ and $\sum_j v_j = 0$, the $i$th row of $W V$ is $-(c / 2) \sum_j \operatorname{sign}(v_i \cdot v_j) v_j$.
Grouping the three sets of rows with equal directions up to sign shows that this sum equals $(2 n / 3) v_i$.
Thus $I + W$ has at least two zero eigenvalues, and it is positive semidefinite by \eqref{eq:anet:U23}.
For $n = 3$ with all off-diagonal entries of $C$ equal to one, the same holds directly.
In both cases $W$ is symmetric, so the skew-symmetric part of the interaction matrix vanishes, and the last statement of \cref{prop:subspaces} gives convergence to a point.
It remains to show that the local public goods game is a game of the form in \cref{thm:spectrum}, with the same best responses.
Write $p = -s_i$ and $b_i(s_i) = g_i(p)$, where $g_i$ is nondecreasing and $1$-Lipschitz and constant outside the range of $p$.
The convex conjugate of $\int_0^p g_i(t) \dd t$ is finite and continuous on the compact range of $g_i$, and it is $1$-strongly convex there.
Indeed, its subdifferential at a point $x$ of the range is the set of $p$ with $g_i(p) = x$, which can be an interval, since $g_i$ can be constant on intervals.
For $x < x'$ in the range, every $p$ with $g_i(p) = x$ and every $p'$ with $g_i(p') = x'$ satisfy $p' - p \ge x' - x$, by the Lipschitz bound.
We extend the conjugate to the whole action interval by quadratic functions with second derivative one, whose slopes at the lower and upper ends of the range are the smallest and the largest value that $p = -s_i$ can take, respectively.
Then every such value of $p$ at which $g_i$ attains an end of its range is a subgradient of the extended function at this end, also if the range is a single point.
The unique maximizer of $x p$ minus this function over the action interval is $g_i(p)$ for every such value of $p$, and subtracting $x_i^2 / 2$ from the function leaves a convex function $\psi_i$, as required by \cref{thm:spectrum}.
This also covers initial actions outside the range of the best responses.

\paragraph{Two fast groups and one slow household.}
Suppose that $n \ge 4$ and $c > 1 / \rho_n$.
Let $m = \lfloor (n - 1) / 2 \rfloor$ and $l = n - 1 - m$, so that $\sqrt{m l} = \rho_n$.
Form two groups $A$ and $B$ of these sizes, whose members have unit speed, and one more household $n$ with speed $b > 0$.
On the subspace of profiles in which all members of a group take the same action, we use the coordinates $X = \sqrt m \, x_A$, $Y = \sqrt l \, x_B$, and $Z = x_n$, where $x_A$ and $x_B$ are the common actions in the two groups.

Take a small $h > 0$, and then choose $v > 1$ close enough to one that $v / \sqrt{m l} < c$ and $0 < v (v - h^2) < 1$.
Give every link between a member of $A$ and a member of $B$ the spillover $v / \sqrt{m l}$, in both directions.
Each member of $A$ receives the spillover $h / \sqrt m$ from household $n$, and household $n$ receives the spillover $h / \sqrt l$ from each member of $B$.
All other spillovers are zero for now.
All members of a group receive the same spillovers and none from their own group, so they have the same best response.
Hence $\sqrt m$ times the mean action of $A$, $\sqrt l$ times that of $B$, and $x_n$ evolve by the same equations as $X$, $Y$, and $Z$, and differences within a group decay at rate one.
In these coordinates, the best responses are the clipped linear functions
\[
    (1 + v + h - v Y - h Z)_+, \quad (1 + v - v X)_+, \quad (1 + h - h Y)_+ .
\]
We implement them with the benefit functions $V_i(t) = L t - t^2 / 2$ and the linear costs $(L - k_i) x_i$, where $k_i$ is the intercept of household $i$'s best response in individual units.
We take a common upper bound on the actions above all these intercepts, and we choose $L$ large enough that the benefits and costs are increasing on the feasible ranges.

At an equilibrium $Y \le 1 + v$, so the third best response is positive, and we can eliminate $Z$.
The first best response then has slope of magnitude at most $v - h^2$ in $Y$, and the second has slope of magnitude at most $v$ in $X$.
Since $v (v - h^2) < 1$, the composition of these two best responses is a strict contraction, so the equilibrium is unique, and it is the interior point $X = Y = Z = 1$.
The characteristic polynomial of the Jacobian on the group means is
\[
    (\lambda + b) \big[(\lambda + 1)^2 - v^2\big] + b v h^2 .
\]
Write it as $\lambda^3 + \alpha_2 \lambda^2 + \alpha_1 \lambda + \alpha_0$, where $\alpha_0 > 0$.
Of the Routh--Hurwitz conditions for stability, the one that changes sign is $H(b) = \alpha_2 \alpha_1 - \alpha_0 > 0$, where
\[
    H = 2 (1 - v^2) + 4 b + 2 b^2 - b v h^2 .
\]
The function $H$ has a simple positive zero.
There $\alpha_1 > 0$, and the roots are $-(2 + b)$ and a simple pair of imaginary roots.
Decreasing $b$ through this zero moves the pair into the right half-plane, since for roots $-p$ and $\theta \pm \ii \omega$ we have $\alpha_2 \alpha_1 - \alpha_0 = -2 \theta \big[(p - \theta)^2 + \omega^2\big]$.

So that the Hopf bifurcation produces an attracting periodic orbit, we add $\gamma m (x_i - 1 / \sqrt m)^4 / 4$ to the cost of each member of $A$, for a small $\gamma > 0$.
In the normalized coordinate, an interior best response $u$ of group $A$ then satisfies $u + \gamma (u - 1)^3 = 1 + v + h - v Y - h Z$.
This change preserves the equilibrium, the linearization at it, and the slope bounds above, and the vector field still has no quadratic terms at the equilibrium.
Let $q$ be a right eigenvector of the Jacobian for the eigenvalue $\ii \omega$ at the bifurcation point.
To determine the sign of the cubic term, we multiply the linear part $L_1$ of the first best response, with $L_1 q = -v q_Y - h q_Z$, by a factor $g$.
This replaces $v^2$ and $v h^2$ by $g v^2$ and $g v h^2$ in the characteristic polynomial.
The derivative of $H$ in $g$ at $g = 1$ is $-2 v^2 - b v h^2 < 0$, so the real part of the critical pair has a strictly positive derivative in $g$ at $g = 1$.
By the first row of the eigenvalue equation, $L_1 q = (1 + \ii \omega) q_X$, which is nonzero, since $q_X = 0$ would give $q = 0$ by the other two rows.
For a real displacement $u'$ from the equilibrium, the quartic term in the cost adds $-\gamma (L_1 u')^3$ to the first best response, up to higher-order terms.
To compute the cubic coefficient, restrict $u'$ to the center eigenspace and write $u' = z q + \bar z \bar q$.
The coefficient of $z^2 \bar z$ in this cubic term, projected with the left eigenvector $r$ normalized by $r q = 1$, is $-3 \gamma |L_1 q|^2$ times the derivative of the critical eigenvalue in $g$.
Indeed, differentiating the eigenvalue equation in $g$ gives $\lambda'(g) = r_1 L_1 q$ at $g = 1$.
Thus the coefficient of $z^2 \bar z$ has negative real part.
Since the vector field has no quadratic terms at the equilibrium, the center manifold has no quadratic part, and the first Lyapunov coefficient equals the real part of this projected coefficient up to a positive factor.
The Hopf bifurcation theorem for $n$-dimensional systems~\cite[Sections~3.4--3.5 and~5.2]{kuznetsov2004elements} therefore gives a hyperbolic attracting periodic orbit for a slightly smaller $b$.
All best responses remain in the interior near the orbit.
Giving the missing links small positive spillovers preserves the attracting periodic orbit and the uniqueness of the equilibrium, by hyperbolicity, compactness, and the invertibility of the equilibrium equations in the interior.
If desired, one can also add a small strictly convex quadratic function to each cost at this last step.
This argument only needs two distinct speeds, with their ratio depending on $c$ and $n$.

\paragraph{Three equal groups with a common speed.}
Normalize the common speed to one.
Suppose that $n = 3 m$ and $c > 3 / n = 1 / m$, and split the households into three groups of size $m$.
Within each group, every two distinct households give each other the spillover $\delta > 0$.
In the cyclic order of the groups, each household receives the spillover $\sigma + \epsilon$ from every member of the next group and $\sigma - \epsilon$ from every member of the previous group, where $\sigma = (1 + (m - 1) \delta) / m$.
We take $\delta$ and $\epsilon$ small enough that all spillovers lie in $(0, c)$, which is possible since $\sigma$ tends to $1 / m < c$ as $\delta$ tends to zero.
Every household has the benefit function of the previous construction and the linear cost $(L - 1) x_i$, so every best response is $(1 - s_i)_+$.
The game then has an interior equilibrium in which all households take the same action.
On deviations that sum to zero within each group, $I + W$ acts as multiplication by $1 - \delta > 0$.
On group means, since $1 + (m - 1) \delta = m \sigma$, the matrix $I + W$ equals $m \sigma \one \one^\top + m \epsilon K$, where $K$ is the cyclic skew-symmetric matrix with rows $(0, 1, -1)$, $(-1, 0, 1)$, and $(1, -1, 0)$.
Since $K \one = 0$ and $K$ has eigenvalues $\pm \ii \sqrt 3$ on the plane of group means that sum to zero, the constant vector has eigenvalue $3 m \sigma$, and on this plane the dynamics are a pure rotation with frequency $\sqrt 3 m \epsilon$.
Hence small displacements from the equilibrium in this plane give periodic solutions, along which all actions and best responses are strictly positive.
To see that the equilibrium is unique, let $y$ be any equilibrium and $\bar x$ the interior one, and let $F(x) = (I + W) x - \one$ be the vector of negative marginal utilities.
The first-order conditions at $y$ give $F(y)^\top (\bar x - y) \ge 0$, and $F(\bar x) = 0$, so $(y - \bar x)^\top (I + W) (y - \bar x) \le 0$.
Since the symmetric part of $I + W$ is positive semidefinite, equality holds, so the interior point $\bar x$ also minimizes $z \mapsto F(y)^\top z$ over the feasible profiles.
Hence $F(y) = 0$, and $y = \bar x$ because $I + W$ is invertible.
\end{proof}

\section{Convergence Using the Nash Gap}\label{app:gap}
\subsection{Proof of Part (ii) of Theorem~\ref{thm:social}}\label{app:thm:social:proof}
\begin{proof}
Write $x$ and $y$ for the actions of the two players, $p(t)$ and $q(t)$ for the best responses that the trajectory follows, and $a$ and $b$ for the speeds, so that $\dot x = a (p - x)$ and $\dot y = b (q - y)$.
If $a = b$, the claim follows from part~(i) of \cref{thm:social}, so assume $a < b$ by symmetry.
We absorb the weights of social concavity into the utilities, which we denote by $u$ and $v$.

\paragraph{Normalizing the utilities.}
We first subtract from each utility a function of the opponent's action, which does not change any unilateral gain.
Fix a Nash equilibrium $(x_*, y_*)$ and consider the inequality
\[
    u(x, y) + v(x, y) \le \max_{\xi} u(\xi, y) + \max_{\eta} v(x, \eta) .
\]
The left side is concave by social concavity.
The right side is convex, since each maximum is a pointwise maximum of convex functions of the opponent's action.
Both sides agree at $(x_*, y_*)$, so an affine function lies between them and agrees with them at $(x_*, y_*)$.
To see this, we separate the hypograph of the left side from the epigraph of the right side by a hyperplane, within the affine hull of the action space times $\R$.
This hyperplane is not vertical, since the two sets have the same base and this base has nonempty relative interior.
Write this affine function as $\alpha(y) + \beta(x)$, where $\alpha$ and $\beta$ are affine and $\alpha(y_*) = u(x_*, y_*)$ and $\beta(x_*) = v(x_*, y_*)$.
Setting $x = x_*$ in the upper bound on this affine function gives $\alpha(y) \le \max_\xi u(\xi, y)$, since $\beta(x_*) = \max_\eta v(x_*, \eta)$.
Similarly, setting $y = y_*$ gives $\beta(x) \le \max_\eta v(x, \eta)$.
Let $U = u - \alpha(y)$ and $V = v - \beta(x)$.
Then
\[
    W = U + V \le 0,\qquad
    M(y) = \max_x U(x, y) \ge 0,\qquad
    N(x) = \max_y V(x, y) \ge 0 .
\]
The functions $U$, $V$, $M$, and $N$ are the functions $U_1$, $U_2$, $M_1$, and $M_2$ of \cref{sec:gap:social}.
The players' gains from deviating are $M - U$ and $N - V$, so the Nash gap in these units is $M + N - W$.
Moreover, $W$ is concave, and $U$ and $M$ are convex in $y$.

\paragraph{The rescaled maxima decay exponentially.}
Let $\lambda = a / b$, $\kappa = 1 - \lambda$, and $L = M(y) / b + N(x) / a$ along the trajectory.
We claim that
\begin{equation}\label{eq:dual}
    L(t) + \int_0^t e^{-a (t - s)} \big[-W(p(s), q(s)) + \kappa M(y(s))\big] \dd s
    \le e^{-a t} L(0) .
\end{equation}
Consider a time step from $t - h$ to $t$, and let $A = 1 - e^{-a h}$ and $B = 1 - e^{-b h}$.
By \eqref{eq:average}, $x(t) = (1 - A) x(t - h) + A \bar p$ and $y(t) = (1 - B) y(t - h) + B \bar q$, where $\bar p$ and $\bar q$ are the averages of $p$ and $q$ over the step with the exponential weights of \eqref{eq:average}.
As in the proof for equal speeds, we use the best responses at the end of the step.
Since $U(p(t), \cdot)$ is convex and $M(y(t)) = U(p(t), y(t))$,
\[
    M(y(t)) \le (1 - B) M(y(t - h)) + B\, U(p(t), \bar q),
\]
and similarly $N(x(t)) \le (1 - A) N(x(t - h)) + A\, V(\bar p, q(t))$.
We divide the first inequality by $b$ and the second by $a$, add them, and subtract $(1 - A) L(t - h)$ from both sides.
The coefficient of $M(y(t - h))$ on the right side is then $(A - B) / b = -\kappa h + O(h^2)$.
After division by $h$, the other terms on the right side tend to $U(p(t), q(t)) + V(p(t), q(t)) = W(p(t), q(t))$ at almost every $t$.
Multiplying by $e^{a t}$, integrating, and using the Lebesgue differentiation theorem as in the proof for equal speeds proves \eqref{eq:dual}.

Since $M, N \ge 0$ and $W \le 0$, \eqref{eq:dual} gives $M(y(t)) \le b L(t) \le C e^{-a t}$ and $N(x(t)) \le C e^{-a t}$, where $C$ denotes a constant that may change from line to line.

\paragraph{The current utilities.}
It remains to show that $W(x(t), y(t)) \to 0$, since then the sum $M + N - W$ of the two gains tends to zero.
For a path $f$ and a starting value $r$, let
\[
    [f]_r(t) = e^{-a t} r + \int_0^t a e^{-a (t - s)} f(s) \dd s
\]
be its exponential average at the slower speed $a$.
Then $x = [p]_{x(0)}$.
Since $q = y + \dot y / b$, integration by parts gives $\bar y := [q]_{y(0)} = \lambda y + \kappa [y]_{y(0)}$.
The concavity of $W$, Jensen's inequality, and \eqref{eq:dual} give
\[
    0 \ge W(x, \bar y) \ge [W(p, q)]_{W(x(0), y(0))} \ge -C e^{-a t} .
\]
Similarly, the convexity of $M$ and \eqref{eq:dual} give $\kappa M([y]_{y(0)}) \le \kappa [M(y)]_{M(y(0))} \le C e^{-a t}$.
Since $U(x, \cdot)$ is convex,
\[
    W(x, \bar y) - N(x) \le U(x, \bar y) \le \lambda U(x, y) + \kappa M([y]_{y(0)}) ,
\]
and together with $U(x, y) \le M(y)$ this gives $|U(x(t), y(t))| \le C e^{-a t}$.
Thus the slower player's gain $M - U$ is $O(e^{-a t})$.

\paragraph{The faster player's gain.}
Over an interval of length $h$, the slower player moves a fraction $A = 1 - e^{-a h}$ of the way toward an average of her best responses, and the faster player moves a larger fraction $B = 1 - e^{-b h}$.
We compare the actual profile at the end of the interval with the profile obtained if both players move by the smaller fraction.
For this common fraction, we can use the concavity of $W$.
For the remaining movement of the faster player, we use the concavity of $V$ in her own action.

Fix $0 < h \le 1$, and use subscripts $0$ and $1$ for values at times $t$ and $t + h$.
Let $P$ and $Q$ be the averages of $p$ and $q$ over this interval with the respective weights in \eqref{eq:average}.
Then
\[
    x_1 = (1 - A) x_0 + A P, \qquad y_1 = (1 - B) y_0 + B Q .
\]
Let $Y = (1 - A) y_0 + A Q$ and $\theta = (1 - B) / (1 - A)$, so that $y_1 = \theta Y + (1 - \theta) Q$.
The two concavity inequalities give
\begin{align*}
    W(x_1, Y) &\ge (1 - A) W_0 + A W(P, Q),\\
    V_1 &\ge \theta V(x_1, Y) + (1 - \theta) V(x_1, Q).
\end{align*}
To combine the two inequalities, write $V(x_1, Y) = W(x_1, Y) - U(x_1, Y)$.
Since $Y$ lies between $y_0$ and $y_1$, convexity gives
\[
    U(x_1, Y) \le (1 - A / B) U(x_1, y_0) + (A / B) U_1 .
\]
Substituting this bound into the inequality for $V_1$ leaves a term $-(\theta A / B) U_1$ on the right.
Let
\[
    J_h = V + \frac{\theta A}{B} U, \qquad
    \Delta = U(x_1, y_0) - U_0 .
\]
Here $\Delta$ is the change in the slower player's utility if she moves from $x_0$ to $x_1$ while her opponent stays at $y_0$.
Using $\theta (1 - A) = 1 - B$ and $\theta (1 - A / B) = (1 - B) (1 - \theta A / B)$, we obtain
\begin{equation}\label{eq:social:step}
\begin{split}
    J_h(t + h) \ge {} & (1 - B) J_h(t) + \theta A W(P, Q) + (1 - \theta) V(x_1, Q)\\
    & {} - \theta (1 - A / B) \Delta .
\end{split}
\end{equation}
Since $M$, $N$, and $|U|$ are $O(e^{-a t})$ and $0 < \theta A / B < 1$, the Nash gap $M + N - W$ differs from $-J_h$ by at most $C e^{-a t}$, uniformly in $h$.

Let $\omega$ be a common modulus of continuity of $U$, $V$, and $W$.
All constants below can depend on the game and the speeds but are independent of $h$ and time.
We first bound the two terms in \eqref{eq:social:step} involving the averages of the best responses.
For almost every $s \in [t, t + h]$, we have $V(x(s), q(s)) = N(x(s)) \ge 0$ and $\|x_1 - x(s)\| \le C h$.
Hence the concavity of $V(x_1, \cdot)$ gives $V(x_1, Q) \ge -\omega(C h)$.

For $W(P, Q)$, we would like to apply Jensen's inequality to the pair $(p, q)$, but the two averages use different weights.
Let $Q'$ be the average of $q$ with the weights used for $P$.
The ratio of the two normalized weight densities lies between $e^{-(b - a) h}$ and $e^{(b - a) h}$, so $\|Q - Q'\| \le C h$.
Thus $W(P, Q) \ge W(P, Q') - \omega(C h)$, and Jensen's inequality gives
\[
    A W(P, Q') \ge \int_t^{t + h} a e^{-a (t + h - s)} W(p(s), q(s)) \dd s .
\]

\paragraph{Summing over the intervals.}
Let $\Delta_+(t)$ be the positive part of $\Delta$ for the interval starting at $t$.
Since $\theta A + 1 - \theta = B$, the sum of the two error terms is at most $B \omega(C h)$ per interval.
For a final time $T = r + k h$ with $0 \le r < h$, we apply \eqref{eq:social:step} successively at the times $t_j = r + j h$ for $0 \le j < k$.
Each term from the interval ending at $t_{j + 1}$ receives the weight $e^{-b (T - t_{j + 1})}$.
Thus the errors from continuity sum to at most $\omega(C h)$.
For each integral, we use $\theta e^{-b (T - t_{j + 1})} \le e^{-a (T - t_{j + 1})}$.
Since $W \le 0$, the total contribution of the integrals to $-J_h(T)$ is at most
\[
    \int_r^T a e^{-a (T - s)} [-W(p(s), q(s))] \dd s
    \le a e^{-a T} L(0)
\]
by \eqref{eq:dual}.
The initial term is $O(e^{-b (T - r)})$.
Writing $G(T)$ for the Nash gap at time $T$, we have proved
\begin{equation}\label{eq:social:steps}
    G(T) \le C e^{-a T} + \omega(C h)
    + \sum_{j = 0}^{k - 1} e^{-b (T - t_{j + 1})} \Delta_+(t_j) .
\end{equation}

The slower player cannot gain more than $M(y_0) - U_0 \le C e^{-a t}$ by changing her action.
Substituting this bound for $\Delta_+$, we can bound the sum in \eqref{eq:social:steps} by
\[
    \frac{C e^{-a (T - h)}}{1 - e^{-(b - a) h}} \le \frac{C' e^{-a T}}{h} .
\]
Here we used $1 - e^{-(b - a) h} \ge h (1 - e^{-(b - a)})$ for $0 < h \le 1$.
We can now choose $h$ as a function of $T$.
Taking $h = e^{-a T / 2}$ gives $G(T) \to 0$, since $\omega(C h) \to 0$.
Thus every limit point is a Nash equilibrium, and by compactness the trajectory converges to the set of Nash equilibria.
If both utilities are Lipschitz continuous, we can take $\omega(s) = C s$, giving $G(T) = O(e^{-a T / 2})$.

\paragraph{When the two gains have the same exponential bound.}
We bounded the gain $\Delta$ over one interval by the entire gain from a best response.
However, the slower player moves only a fraction $A$ of the way toward $P$.
Under either of the two additional assumptions on the slower player's utility below, we show that $\Delta_+ \le C A (e^{-a t} + \omega(C h))$.
Since $A \le a h$, this cancels the factor $1 / h$, and the continuity error vanishes as $h$ tends to zero.
Consider the function
\[
    f(s) = U(x_0 + s (P - x_0), y_0) - U_0, \qquad 0 \le s \le 1 .
\]
We have $f(A) = \Delta$ and $f(s) \le M(y_0) - U_0 \le C e^{-a t}$.
Although $P$ need not be a best response to $y_0$, it is an average of best responses to actions within distance $C h$ of $y_0$.
For almost every $\tau \in [t, t + h]$, we have $U(p(\tau), y_0) \ge M(y(\tau)) - \omega(C h) \ge -\omega(C h)$.
By concavity in the first argument, $U(P, y_0) \ge -\omega(C h)$.
Thus $f(1) \ge -\omega(C h) - C e^{-a t}$.
By concavity and $f(0) = 0$, we obtain
\[
    \max_{0 \le s \le 1} |f(s)| \le C e^{-a t} + \omega(C h) .
\]

Suppose first that the slower player's utility is a polynomial of degree at most $d$ in her own action for every action of the other player.
Then $f$ is also a polynomial of degree at most $d$.
Differentiation is a bounded linear operator on the finite-dimensional space of polynomials of degree at most $d$ with the supremum norm on $[0, 1]$.
Consequently
\[
    \Delta_+ \le |f(A) - f(0)| \le A \|f'\|_\infty
      \le A C_d \|f\|_\infty \le C A (e^{-a t} + \omega(C h)) .
\]

Suppose instead that the slower player's utility is $C^2$ and uniformly strongly concave in her own action.
Strong concavity gives
\[
    f(1/2) - f(1)/2 \ge \frac{\mu}{8} \|P - x_0\|^2
\]
for some $\mu > 0$.
Thus $\|P - x_0\|^2 \le C \max_{0 \le s \le 1} |f(s)|$.
Since $|f''(s)| \le C \|P - x_0\|^2$, Taylor's theorem gives $f(A) \le A f(1) + C A \|P - x_0\|^2$.
This gives the same bound on $\Delta_+$.

Substituting the improved bound on $\Delta_+$ into \eqref{eq:social:steps} and summing as before gives
\[
    G(T) \le C \Big(1 + \frac{A}{h}\Big) e^{-a T}
    + C \Big(1 + \frac{A}{B}\Big) \omega(C h) .
\]
Since $A \le a h$ and $A < B$, both factors in parentheses are bounded independently of $h$.
Letting $h$ tend to zero for fixed $T$ gives $G(T) \le C e^{-a T}$.
If both utilities are $C^2$ and uniformly strongly concave in the players' own actions, then the game is strongly monotone, so the equilibrium is unique (\cref{sec:model:structure}), and \cref{lem:rates:distance} gives the claimed bound on the distance to it.
\end{proof}

\subsection{Proof of Theorem~\ref{thm:social:robust}}\label{app:thm:social:robust:proof}
\begin{proof}
Multiply the utilities by the weights from social concavity, and rescale time so that $\amax = 1$.
As in \cref{sec:gap:social}, let $r_i = a_i / \amax$ and $d_i = b_i - x_i$, and let $y$ be the profile with $y_i = x_i + r_i d_i$, so that $z = y - x$ is the velocity.
For each player, let $M_i$ be the minimum of $-d_i^\top \nabla^2_{ii} u_i(w) d_i$ over $w \in X$.
We bound the derivative of the weighted Nash gap $V = \sum_i r_i g_i$.

\paragraph{One term for each player.}
The best responses are unique, so by the envelope theorem and convexity in the opponents' actions,
\[
    \dot V \le \sum_i r_i
    \big[ u_i(b_i, y_{-i}) - u_i(x) - g_i - \nabla u_i(x)^\top z \big].
\]
Strong concavity along the segment from $x_i$ to $b_i$, with the opponents held at $y_{-i}$, gives
\[
    r_i u_i(b_i, y_{-i}) \le u_i(y) - (1 - r_i) u_i(x_i, y_{-i})
    - \tfrac12 r_i (1 - r_i) M_i .
\]
We sum over the players and bound $\sum_i u_i(y)$ from above by the tangent plane at $x$, which is possible because this sum is concave.
We also bound each $u_i(x_i, y_{-i})$ from below by its tangent plane in the opponents' actions at $x$.
The terms involving derivatives in the opponents' actions cancel, which leaves
\begin{equation}\label{eq:social:partial}
    \dot V \le \sum_i r_i \left[-g_i + (1 - r_i)
    \left(\nabla_i u_i(x)^\top d_i - M_i / 2\right)\right].
\end{equation}

\paragraph{The term of one player.}
Fix a player and omit the index $i$.
Let $f(s) = u_i(x_i + s d_i, x_{-i})$ and $H(s) = -f''(s)$ for $0 \le s \le 1$.
Since $f$ is maximized at $s = 1$, we have $f'(1) \ge 0$, with equality if the best response is an interior point.
Integrating twice gives
\[
    g = f'(1) + \int_0^1 s H(s) \dd s, \qquad
    f'(0) = f'(1) + \int_0^1 H(s) \dd s .
\]
Thus the expression in brackets in \eqref{eq:social:partial} is
\begin{align*}
    &-r f'(1) - \tfrac12 (1 - r) M + \int_0^1 (1 - r - s) H(s) \dd s \\
    &\qquad \le -r f'(1) - \tfrac12 \big[r - (\kappa - 1) (1 - r)^2\big] M .
\end{align*}
For the inequality, we use $H(s) \le \kappa M$ for $s \le 1 - r$ and $H(s) \ge M$ for $s \ge 1 - r$.
Since $r \ge 1 / R$, the coefficient of $M$ in square brackets is nonnegative by \eqref{eq:social:ratio}.
If it is positive, the bound is at most a negative constant times $g$, since $g \le f'(1) + \kappa M / 2$.

\paragraph{When the coefficient vanishes.}
In this case $\kappa > 1$ and $0 < r < 1$.
If $d_i = 0$, the term is zero, so suppose that $d_i \ne 0$.
Equality in the integral bound would require the continuous function $H / M$ to jump from $\kappa$ to $1$ at $s = 1 - r$, so the inequality is strict.
We claim that its slack is at least a positive constant times $M$.
To see this, write $d_i = \ell v$ with $\|v\| = 1$.
Both $H$ and $M$ contain the factor $\ell^2$, and after we cancel it, $H / M$ depends continuously on the profile, on $v$, and on $\ell$, even at $\ell = 0$.
These parameters range over a compact set, and $M / \ell^2$ is bounded away from zero by strong concavity.
Hence the slack divided by $M$ attains a positive minimum.
As before, it follows that the term is at most a negative constant times $g$.

In all cases, $\dot V \le -c V$ for some $c > 0$, so the Nash gap decays exponentially.
The equilibrium is unique because the game is strongly monotone (\cref{sec:model:structure}).
Convergence to it and the bound on the distance follow by integrating the velocities, as in \cref{lem:rates:distance}.
\end{proof}

\subsection{Proof of Theorem~\ref{thm:conflict}}\label{app:thm:conflict:proof}
\begin{proof}
\Cref{sec:gap:conflict} shows that the two conditions suffice, so it remains to construct the counterexamples.
We use two different constructions.
If condition (i) holds and condition (ii) fails, we prescribe a circular trajectory and then choose the curvature of the costs such that nearby trajectories approach it.
If condition (i) fails, we obtain a periodic orbit from the linearization at the equilibrium by a Hopf bifurcation.

\paragraph{Prescribing the payoffs.}
We first show that we can prescribe the interactions and the costs directly, without checking that the interactions come from winning probabilities.
Let $f_{ij} = -f_{ji}$ be smooth functions on a compact box that are concave in $x_i$ and convex in $x_j$, and let $c_i^0$ be smooth convex functions.
We construct winning probabilities and costs such that every player $i$ with at least one neighbor has the same best responses as with the utility $\sum_{j \sim i} v_{ij} f_{ij} - c_i^0$.
Up to additive constants in the costs, let
\[
    p_{ij} = \tfrac12 + \epsilon \big[f_{ij} + \Lambda (\one^\top x_i - \one^\top x_j)\big], \qquad
    c_i = \epsilon \Big[c_i^0 + \Lambda \sum_{j \sim i} v_{ij} \one^\top x_i\Big] .
\]
Then
\[
    u_i = \sum_{j \sim i} \frac{v_{ij}}{2}
    + \epsilon \Big(\sum_{j \sim i} v_{ij} f_{ij} - c_i^0\Big)
    - \epsilon \Lambda \sum_{j \sim i} v_{ij} \one^\top x_j ,
\]
and the last term does not depend on $x_i$.
We choose $\Lambda$ large enough that, as in a contest, each winning probability increases with the player's own action and the cost of each player with at least one neighbor is increasing.
We then choose $\epsilon > 0$ small enough that the winning probabilities lie in $(0, 1)$.

In both constructions below, only the players on a path or on a cycle interact.
We let $f_{ij} = 0$ on all other edges, and the other players have strictly convex quadratic costs.
For an isolated player we can take the action set $[-1, 1]^2$ and the cost $\|x_i\|^2$, so her unique best response is the interior point zero.
If condition (i) holds, there are positive weights $\lambda_i$ with $\lambda_i v_{ij} = \lambda_j v_{ji}$, as in \cref{sec:gap:conflict}.
We can then also prescribe functions $\phi_{ij} = -\phi_{ji}$ on the edges by taking $f_{ij} = \phi_{ij} / (\lambda_i v_{ij})$, since this gives $f_{ij} = -f_{ji}$.
Each player $i$ then has the same best responses as with the utility $\sum_{j \sim i} \phi_{ij} - \lambda_i c_i^0$.

\paragraph{A circular trajectory on a path.}
Suppose that condition (i) holds and condition (ii) fails, so that some path of length two has endpoints with different speeds.
We call its middle vertex the center and its two endpoints the leaves.
We normalize the speed of the center to one, and we write $R > h > 0$ for the speeds of the two leaves.
We make no assumption on how the speed of the center compares with $R$ and $h$.
We identify $\R^2$ with $\mathbb C$, so that multiplication by a complex number is a linear map of $\R^2$, and we use the real inner product.
In this proof, $X$ denotes the action of the center, and $y$ and $z$ denote the actions of the fast and the slow leaf.

We want the dynamics to have the trajectory $X = y = z = \xi$, where $\xi(t) = e^{\ii H t} / (1 + \ii H)$ for a large $H$.
The best responses of the center, the fast leaf, and the slow leaf must then be
\[
    (1 + \ii H) \xi, \qquad (1 + \ii H / R) \xi, \qquad (1 + \ii H / h) \xi .
\]
As $H \to \infty$, their radii tend to $1$, $1 / R$, and $1 / h$, whereas the radius of the trajectory tends to zero.
We can therefore let the interactions depend on the current actions near the origin and switch them off near the best responses.

Choose a small $s > 0$, let $\rho = s R$ and $\nu = (1 - s) h$, and choose positive numbers $\alpha$ and $\beta$ with
\begin{equation}\label{eq:aconflict:G2}
    \alpha + \beta = 1 + \rho + \nu, \qquad \alpha < R, \qquad \beta < 1 - s .
\end{equation}
This is possible since for $s = 0$ the two upper bounds sum to $R + 1 > 1 + h$.
The equation will ensure the first-order condition of the center along the trajectory.
By the upper bounds, there are $b_y > 1 / R$ and $b_X > 1$ with $\alpha b_y < 1$ and $\beta b_X < \nu / h$.

For large $H$, let $B = \alpha - \rho + \ii s H$ and $A = -\nu + \ii (1 - s) H$.
We define the interactions and the costs by the two functions
\[
\begin{aligned}
    F(X, y) &= q_X(|X|) - \mu |X|^2 / 2
        + \alpha \langle k_X(|X|) X, g_y(y) \rangle - \rho |y|^2 / 2
        - \langle X, B y \rangle ,\\
    G(z, X) &= q_z(|z|)
        + \beta \langle k_z(|z|) z, g_X(X) \rangle - \mu |X|^2 / 2
        + \langle X, A z \rangle .
\end{aligned}
\]
The utilities of the center, the fast leaf, and the slow leaf are $-F + G$, $F$, and $-G$, respectively.
Here $q_X$ and $q_z$ are radial costs, and the smooth cutoff functions $k_X$ and $k_z$ equal one near zero and vanish at larger radii.
The function $g_y$ is a smooth radial truncation of the identity.
It equals the identity on a disk of radius slightly larger than $1 / R$, and its norm is at most $b_y$.
Similarly, $g_X$ equals the identity on a disk of radius slightly larger than one, and its norm is at most $b_X$.
The action sets of the fast leaf and the center contain the corresponding disks in their interiors, and the action set of the slow leaf contains a disk around zero of radius larger than $1 / h$.
We now choose the costs and the cutoffs such that $F$ and $G$ are strongly convex in their first and strongly concave in their second argument.

\paragraph{Switching off an interaction.}
Consider a term $\gamma \langle k(|X|) X, g(y) \rangle$ with $\gamma > 0$ and $\|g\| \le b$, and a radius $r_*$ at which the cost should have a given derivative $q'(r_*) > \gamma b$ and a given positive second derivative.
We construct a cutoff $k$ that vanishes near $r_*$ and a cost $q$ such that the sum $q(|X|) + \gamma \langle k(|X|) X, g(y) \rangle$ is strongly convex in $X$ for every $y$.
Switching off the interaction introduces curvature of the wrong sign, and we show that the cost can compensate for it if its radial derivative increases by slightly more than $\gamma b$ in the process.

Fix a small $r_0 > 0$, let $L$ be large, and let $r_- = r_0 e^{-L}$ and $k(r) = \chi(\log(r / r_-) / L)$, where $\chi$ is a smooth decreasing function that equals one up to $1 / 4$ and zero from $3 / 4$ onward.
In this paragraph, dots denote derivatives with respect to $\log r$.
In a direction with radial component $u$ and tangential component $v$, the second derivative of $k(|X|) X$, multiplied by $r$, has the radial and tangential components
\[
    (\dot k + \ddot k) u^2 + \dot k v^2 \quad\text{and}\quad 2 \dot k u v .
\]
Since $|\dot k| \le C / L$, $|\ddot k| \le C / L^2$, and $2 |u v| \le L^{-1/2} u^2 + L^{1/2} v^2$, the curvature of the wrong sign, multiplied by $r$, is at most
\[
    \big[\gamma b (-\dot k) + C_1 L^{-3/2}\big] u^2 + C_1 L^{-1/2} v^2 ,
\]
and it vanishes where $k$ is constant.

We build the cost as follows, starting with a small constant second derivative and $q'(0) = 0$.
The tangential curvature of $q$ is $q'(r) / r$.
To make it large enough, we add to $q''$ a smooth bump with integral $2 C_1 L^{-1/2}$ in the interval $(r_- / 2, r_-)$.
To compensate for the radial curvature, we add $[\gamma b (-\dot k) + C_1 L^{-3/2} \zeta] / r$ to $q''$ on $(r_-, r_0)$, where $\zeta$ is a smooth cutoff that equals one on the support of $\dot k$.
Both additions together increase $q'$ by $\gamma b + O(L^{-1/2})$.
Since $q'(r_*) > \gamma b$, we can prescribe the second derivative near $r_*$ after a sufficiently short transition, and we can reach the prescribed value of $q'(r_*)$ by adding another positive bump between $r_0$ and $r_*$.
The resulting cost is smooth and uniformly strongly convex on the whole box, and it is quadratic near the origin.

\paragraph{Choosing the costs.}
We first apply this construction to $q_X$ and $k_X$ with coefficient $\alpha$, truncation $g_y$, and $r_* = 1$.
This is possible since $\alpha b_y < 1$.
We require $q_X'(1) = 1$ and $q_X''(1) = 1 + \eta$ for a small $\eta \ge 0$, and that $q_X'(r) = r$ near $r = 1$ if $\eta = 0$.
We choose $r_0$ so small that $\alpha r_0 \|D^2 g_y\|_\infty < \rho / 2$, which makes $F$ strongly concave in $y$.
We can choose these costs such that the curvature of $q_X(|X|) + \alpha \langle k_X(|X|) X, g_y(y) \rangle$ in $X$ has a positive lower bound that does not depend on $\eta$.
We then choose $\mu > 0$ smaller than half of this bound, so that $F$ is strongly convex in $X$.

Next, we apply the construction to $q_z$ and $k_z$ with coefficient $\beta$, truncation $g_X$, and $r_* = 1 / h$.
We require $q_z'(r) = \nu r$ in a neighborhood of $1 / h$, which is possible since $\beta b_X < \nu / h$.
We choose the support of $k_z$ so close to zero that $\beta \sup_r |k_z(r) r| \, \|D^2 g_X\|_\infty < \mu / 2$.
Then $G$ is strongly convex in $z$ and strongly concave in $X$.
None of these choices depends on $H$.

\paragraph{The equilibrium and the orbit.}
The payoffs at the two ends of each edge are opposite, so the mixed derivatives cancel in the symmetric part of the Jacobian of the negative pseudo-gradient.
Hence the game is strongly monotone, and by \cref{thm:rosen} the origin is its unique equilibrium and is locally attracting.

Now consider the trajectory $X = y = z = \xi$.
For large $H$, the cutoffs $k_X$ and $k_z$ equal one at the current actions and zero at the required best responses of the center and the slow leaf, and the truncations equal the identity at the current actions and at the required best responses.
The first-order conditions of the center, the fast leaf, and the slow leaf are therefore
\[
    B + A + \beta = 1 + \ii H, \qquad
    \alpha - \bar B = \rho (1 + \ii H / R), \qquad
    -\bar A = \nu (1 + \ii H / h) ,
\]
and they hold by \eqref{eq:aconflict:G2}.
Since the utilities are concave in the players' own actions, the required best responses are indeed optimal.
They and the actions along the trajectory lie in the interiors of the action sets.

\paragraph{Attraction in the rotating frame.}
We first let $\eta = 0$.
Consider the frame that rotates with the trajectory, i.e., multiply all actions by $e^{-\ii H t}$.
Let $u$, $v$, and $w$ be the perturbations of $X$, $y$, and $z$ in this frame, and let $r = u - v$ and $l = u - w$.
Near the orbit, the best responses are $B y + (A + \beta) z$ for the center, $(1 + \ii H / R) X$ for the fast leaf, and $(1 + \ii H / h) X$ for the slow leaf.
With $e = (1, 1)^\top$ and $d = (B, A + \beta)$, the linearized equations are therefore
\[
    \dot u = -d (r, l)^\top, \qquad \dot v = (R + \ii H) r, \qquad \dot w = (h + \ii H) l ,
\]
and $(r, l)^\top$ evolves according to the matrix
\[
    T = -\diag(R + \ii H, h + \ii H) - e d .
\]

We show that both eigenvalues of $T$ have negative real parts if $H$ is large.
Let $q = (s, 1 - s)$ and $\bar a = s R + (1 - s) h$, and write $T = -\ii H (I + e q) + T_0$, where $T_0$ does not depend on $H$.
Since $q e = 1$, the first term has the eigenvalues $-2 \ii H$ and $-\ii H$.
The vectors $q$ and $e$ are left and right eigenvectors for the first of them, and $d e = 1 + \ii H$.
Thus the real part of the corresponding eigenvalue of $T$ tends to $q T_0 e = -\bar a - 1$ as $H \to \infty$.
Computing the trace shows that the real part of the other eigenvalue tends to $-(1 - s) R - s h$.
Both limits are negative.

The remaining two eigenvalues of the linearization are zero, since the complex number $j = u + d T^{-1} (r, l)^\top$ is constant along the linearized motion.
We now increase $\eta$ slightly, which makes one of these eigenvalues negative.
Let $P$ be the projection onto the radial direction, which is the real axis in the rotating frame.
At the best response of the center, the inverse of the Hessian of the cost $q_X$ changes by $-\eta P / (1 + \eta)$.
Hence the term $-\eta P [(1 + \ii H) u - d (r, l)^\top] / (1 + \eta)$ is added to $\dot u$, and therefore also to $\dot r$ and $\dot l$.
On the kernel of the original linearization, where $r = l = 0$ and $u = j$, this adds to $\dot j$, to first order in $\eta$, the term
\[
    -\eta \beta_* P [(1 + \ii H) j], \qquad \text{where } \beta_* = 1 + d T^{-1} e .
\]
This linear map has rank one and trace $-\eta \operatorname{Re}((1 + \ii H) \beta_*)$.
To determine the sign of the trace, we compute
\[
    \beta_* = \Big(1 + \frac{B}{R + \ii H} + \frac{A + \beta}{h + \ii H}\Big)^{-1}
    = \Big(2 + \frac{1 - \bar a}{\ii H} + O(H^{-2})\Big)^{-1} ,
\]
so $\operatorname{Re}((1 + \ii H) \beta_*)$ tends to $(1 + \bar a) / 4 > 0$ as $H \to \infty$.
We fix a sufficiently large $H$.
For small $\eta > 0$, one of the two eigenvalues then remains zero, because the orbit can be translated in time, and the other becomes negative.

All terms of $F$ and $G$ are unchanged when we rotate the three actions by a common angle, and the constraints do not bind near the orbit.
Hence the orbit consists of equilibria of the dynamics in the rotating frame, and all its multipliers except the one for translation in time have modulus less than one.
Thus the orbit is attracting.

\paragraph{Cycles with unequal products of stakes.}
Suppose now that condition (i) fails.
Take a simple cycle on which it fails, let $n \ge 3$ be its length for the rest of the proof, and orient it such that $\prod_i v_{i, i + 1} / v_{i + 1, i} > 1$.
Choose $r > s > 0$ with $r - s = 1$ and such that $(r / s)^n$ equals this product.
There are positive numbers $w_i$ for the vertices and $d_i$ for the edges of the cycle such that
\[
    w_i v_{i, i + 1} d_i = r, \qquad w_{i + 1} v_{i + 1, i} d_i = s .
\]
Indeed, we can choose one of the $w_i$ and determine the other numbers from these equations along the cycle, and this is consistent since $(r / s)^n$ equals the ratio of the two products of stakes.

We again use complex coordinates for the actions, with the real inner product.
On the cycle, let
\[
    f_{i, i + 1} = t d_i \langle x_i, e^{\ii \theta} x_{i + 1} \rangle, \qquad
    f_{i + 1, i} = -f_{i, i + 1}, \qquad
    w_i c_i^0(x_i) = |x_i|^2 / 2 + |x_i|^4 / 4 ,
\]
where $t$ is close to one and $\theta$ is close to zero.
All players on the cycle choose actions from the same compact square around zero.
By the construction at the beginning of the proof, player $i$ has the same best responses as with a utility whose gradient with respect to $x_i$ is
\begin{equation}\label{eq:aconflict:G6}
    t (K_\theta x)_i - x_i - |x_i|^2 x_i, \qquad
    K_\theta = r e^{\ii \theta} P - s e^{-\ii \theta} P^\top, \qquad (P x)_i = x_{i + 1} .
\end{equation}

We first consider $t = 1$ and $\theta = 0$, and show that zero is the only Nash equilibrium.
The optimality conditions at an equilibrium $x$, evaluated at zero and summed over the players, give
\[
    \operatorname{Re} \langle x, (K_0 - I) x \rangle \ge \sum_i |x_i|^4 .
\]
Since $r - s = 1$, the symmetric part of $K_0$ is $(P + P^\top) / 2 \preceq I$, so $x = 0$.
By compactness, all equilibria for nearby parameters are close to zero.
They are therefore interior, and \eqref{eq:aconflict:G6} vanishes at them.

Where the constraints do not bind, the best response $b$ of player $i$ to $u = t (K_\theta x)_i$ solves $b + |b|^2 b = u$, so $b = u - |u|^2 u + O(|u|^5)$ has no quadratic terms.
Let $D = \diag(a_i)$.
The linearization at zero is the complex matrix $D (t K_\theta - I)$, viewed as a real linear map.
At $(t, \theta) = (1, 0)$, it has the eigenvalue zero with right eigenvector $\one$ and left eigenvector $\one^\top D^{-1}$.
In the inner product $\operatorname{Re}(x^* D^{-1} y)$, the quadratic form of $D (K_0 - I)$ is $x^* ((P + P^\top) / 2 - I) x \le 0$, and it vanishes only for constant vectors.
Hence the kernel consists of the constant vectors, and all nonzero eigenvalues have negative real parts.
Moreover, the eigenvalue zero is simple, since the product of its left and right eigenvectors is positive.
For nearby parameters, let $\lambda$ be the eigenvalue close to zero.
Its derivatives at $(1, 0)$ are
\[
    \partial_t \lambda = \frac{n}{\sum_i a_i^{-1}}, \qquad
    \partial_\theta \lambda = \frac{\ii (r + s) n}{\sum_i a_i^{-1}} .
\]
Thus for each small $\theta > 0$ there is a critical value $t_c = 1 + O(\theta^2)$ at which $\lambda$ crosses the imaginary axis with nonzero frequency and positive speed.
Apart from $\lambda$ and its conjugate in the real representation, all eigenvalues have negative real parts.

We next show that zero is still the only Nash equilibrium if $t = t_c + o(\theta^2)$ and $\theta$ is small.
Suppose that $x \ne 0$ is another one, and expand it in the orthonormal Fourier basis of $P$.
The eigenvalues of $t K_\theta - I$ have real parts $t \cos(\theta + 2 \pi j / n) - 1$ for $j = 0, \ldots, n - 1$.
For the constant mode $j = 0$ this is $O(\theta^2)$, and for the other modes it is bounded above by a negative constant.
We multiply \eqref{eq:aconflict:G6} by the conjugate of $x_i$ and sum over $i$.
The real part shows that the squared norm of the nonconstant modes of $x$ is $O(\theta^2)$ times the squared norm of its constant mode.
In the imaginary part, the constant mode has the coefficient $t (r + s) \sin \theta$, which is positive and of order $\theta$, and the other coefficients are bounded.
For sufficiently small $\theta$ the imaginary part therefore cannot vanish, a contradiction.

It remains to determine the sign of the cubic coefficient.
At $t = t_c$, let $v$ be the eigenvector for $\lambda$, and let $l^*$ be the left eigenvector with $l^* v = 1$.
We normalize them such that $v \to \one$ as $\theta \to 0$.
The dynamics near zero are unchanged when all actions are multiplied by a common complex number of modulus one.
In the coordinate $z = l^* x$ on the center manifold, the only possible cubic term is therefore a multiple of $z |z|^2$.
Since the vector field has no quadratic terms, its coefficient is
\[
    -l^* D \big(|t K_\theta v|^2 \, t K_\theta v\big) \longrightarrow -\frac{n}{\sum_i a_i^{-1}}
    \qquad \text{as } \theta \to 0 ,
\]
where the products are taken entry by entry.
Hence the Hopf bifurcation is supercritical.
We fix a sufficiently small $\theta > 0$ and then choose $t$ slightly larger than $t_c$, with $t - t_c < \theta^3$.
This gives a hyperbolic attracting periodic orbit along which all actions and best responses are interior, and the equilibrium remains unique.
In this construction the equilibrium is unstable, whereas in the construction on a path it is locally attracting.
\end{proof}

\subsection{Proof of Theorem~\ref{thm:rosen}}\label{app:thm:rosen:proof}
\begin{proof}
We use the notation of \cref{sec:gap:monotone} and work in the affine hulls of the action sets.

\paragraph{Local stability under strong monotonicity.}
Strong monotonicity implies that each utility is uniformly strongly concave in the player's own action.
Comparing the optimality conditions for the best responses to two profiles of the other players' actions then shows that the best responses are Lipschitz continuous, since the mixed second derivatives are bounded.
At the equilibrium all the segments in \eqref{eq:rows} reduce to the same point.
Since the utilities are twice continuously differentiable, the right side of \eqref{eq:rows} is at most $-\mu \|z\|^2 / 2$ in a neighborhood of the equilibrium.
The equilibrium is the only zero of $G_a$, so the sublevel sets $\{G_a \le \epsilon\}$ for small $\epsilon > 0$ lie in this neighborhood.
These sets are forward invariant.
To bound the rate, let $h_i = -F_i(b_i, x_{-i})^\top d_i \ge 0$ and let $L > 0$ bound the norms of the Hessians $\nabla^2_{ii} u_i$.
A Taylor expansion at $b_i$ gives $g_i \le h_i + L \|d_i\|^2 / 2$.
Keeping the terms $-a_i^2 h_i$ that we dropped in \eqref{eq:rows}, we obtain on these sets
\[
    -\dot G_a \ge \sum_i a_i^2 \big(h_i + \mu \|d_i\|^2 / 2\big)
    \ge \amin \min\{1, \mu / L\} \, G_a .
\]
Thus $G_a$ decays exponentially from every sufficiently close initial profile.
By strong concavity and \cref{lem:rates:distance}, the distance to the equilibrium decays with at least half of this exponent.

\paragraph{Bilinear interactions and strong monotonicity.}
With bilinear interactions, the mixed derivatives $D_j F_i = -A_{ij}$ are constant, and $D_i F_i = \nabla^2 c_i$ depends only on $x_i$.
Hence every row in \eqref{eq:rows} can be integrated along the segment from $x$ to $x + d$, and keeping the terms that we dropped there gives
\[
    \dot G_a = -\sum_i a_i^2 h_i - \int_0^1 z^\top DF(x + \theta d) z \dd \theta .
\]
Strong monotonicity bounds the integral below by $\mu \|z\|^2 = \mu \sum_i a_i^2 \|d_i\|^2$, so the same Taylor bound gives
\[
    -\dot G_a \ge \sum_i a_i^2 \big(h_i + \mu \|d_i\|^2\big)
    \ge \min\{1, 2 \mu / L\} \sum_i a_i^2 g_i
    \ge \amin \min\{1, 2 \mu / L\} \, G_a .
\]
Thus for $\delta = \amin \min\{1, 2 \mu / L\}$ we have $G_a(x(t)) \le e^{-\delta t} G_a(x(0))$ for all $t \ge 0$.
As in the local argument, \cref{lem:rates:distance} shows that the distance to the equilibrium is $O(e^{-\delta t/2})$.

\paragraph{Bilinear interactions and strict monotonicity.}
Strict monotonicity implies that each utility is strictly concave in the player's own action, so the best responses are unique and continuous.
By \eqref{eq:rows} and monotonicity, $G_a$ is nonincreasing along every trajectory, so it is constant on the limit set.
Consider a complete trajectory in the limit set.
Along it, $\dot G_a = 0$, so the formula for $\dot G_a$ above gives $h_i = 0$ for every $i$ and $z^\top \sym(DF(x + \theta d)) z = 0$ for all $\theta \in [0, 1]$.
Let $e$ be the unique Nash equilibrium and $\nu_i = -F_i(b_i, x_{-i})$.
By optimality, $\nu_i$ lies in the normal cone of $X_i$ at $b_i$, and since $h_i = \nu_i^\top (b_i - x_i) = 0$, it also lies in the normal cone at $x_i$.
Since $\sym(DF)$ is positive semidefinite, $z^\top \sym(DF(x + \theta d)) z = 0$ implies $\sym(DF(x + \theta d)) z = 0$.
The off-diagonal blocks of $DF$ are constant, so the block $\nabla^2 c_i(x_i + \theta d_i) z_i$ of this equation, and hence $\nabla^2 c_i(x_i + \theta d_i) d_i$, does not depend on $\theta$.
Integrating over $\theta \in [0, 1]$ shows that $\nabla^2 c_i(x_i) d_i = \nabla c_i(b_i) - \nabla c_i(x_i) = -F_i(x) - \nu_i$.

We now use the second function from \cref{sec:gap:monotone},
\[
    R_e(x) = \sum_i \frac{1}{a_i} \big[c_i(e_i) - c_i(x_i) - \nabla c_i(x_i)^\top (e_i - x_i)\big] ,
\]
which is nonnegative by the convexity of the costs.
Using $\dot x_i = a_i d_i$ and the identity just shown, we obtain
\[
    \dot R_e = -(x - e)^\top (F(x) + \nu) \le -(x - e)^\top (F(x) - F(e)) .
\]
The inequality holds since $\nu_i^\top (e_i - x_i) \le 0$, because $\nu_i$ lies in the normal cone at $x_i$, and since $F(e)^\top (x - e) \ge 0$ by the optimality conditions at $e$.
By strict monotonicity, $\dot R_e < 0$ whenever $x \ne e$.
Now let $\hat x$ be a point of the limit set at which $R_e$ attains its maximum over this set, and consider a complete trajectory in the limit set through $\hat x$.
Before this trajectory reaches $\hat x$, the function $R_e$ is at most $R_e(\hat x)$ along it.
Since $R_e$ is also nonincreasing, it is constant during this time, so the trajectory stays at $e$.
Hence $\hat x = e$, and $R_e = 0$ on the limit set.
It follows that $\dot R_e = 0$ along every complete trajectory in the limit set, so the limit set consists of $e$ alone.
Thus the original trajectory converges to $e$.
\end{proof}

\subsection{Proof of Theorem~\ref{thm:null}}\label{app:null}
\begin{proof}
We allow additional costs that need not be smooth, since we use one of the estimates below for such costs in \cref{app:rates:null}.
After absorbing the weights into the utilities, let $u_i(x) = -f_i(x) - \psi_i(x_i)$, where $f_i$ is twice continuously differentiable and $\psi_i$ is continuous and convex, and let $F_i = \nabla_i f_i$.
We set $\psi_i = +\infty$ outside $X_i$, so that the subgradients of $\psi_i$ incorporate the constraints.
The assumptions of the theorem on derivatives refer to the functions $f_i$, and the theorem itself is the case $\psi_i = 0$ on $X_i$.
Thus $D_i F_i(e)$, the Hessian of $f_i$ in player $i$'s own action, is positive definite.
Let
\[
    D = \diag(D_i F_i(e)), \qquad S = \sym DF(e), \qquad T = \diag(a_i I) .
\]
By monotonicity, $S \succeq 0$.
We write $\alpha \asymp \beta$ for two nonnegative quantities if each of them is at most a constant times the other.

\paragraph{Best responses near the equilibrium.}
Each utility is concave in the player's own action by monotonicity, and $D_i F_i(e)$ is positive definite, so $e_i$ is the only best response to $e_{-i}$.
By compactness, all best responses to nearby actions of the other players are close to $e_i$, where the utility is strongly concave in player $i$'s action, so they are unique as well.
Comparing the optimality conditions for two profiles of the other players' actions shows that they are Lipschitz continuous, since the mixed derivatives are bounded.

\paragraph{An auxiliary path.}
As explained in \cref{sec:gap:monotone}, we want to bound the length of the trajectory by combining the Nash gap with a weighted squared distance from $e$.
There is a difficulty if $e$ lies on the boundary of $X$.
The players' gains at $x(0)$ can then be linear in $\|x(0) - e\|$, and their square root, which enters the bound on the length, is much larger than this distance.
We therefore introduce a second path $y$ that follows the same best responses $b = b(x)$ but starts at $e$.
Its initial gain is quadratic in $\|x(0) - e\|$, and its distance from $x$ decays exponentially.
To bound the Nash gap itself, we will instead let $y$ start at $x(0)$, so that it coincides with $x$.

Let
\[
    \dot y = v = T (b - y), \qquad r = x - y, \qquad h = y - e .
\]
Then $\dot r = -T r$ and $\dot x = v - T r$.
We use the two functions
\[
    Q = \sum_i a_i \big[u_i(b_i, x_{-i}) - u_i(y_i, x_{-i})\big], \qquad
    W = \tfrac12 h^\top D T^{-1} h .
\]
The first is the weighted sum of the gains of players who play $y_i$ against $x_{-i}$, and it equals $G_a(x)$ if $y = x$.
By the optimality of $b_i$, the vector $\eta_i = -F_i(b_i, x_{-i})$ is a subgradient of $\psi_i$ at $b_i$, so
\[
    B = \sum_i B_i, \qquad B_i = \psi_i(y_i) - \psi_i(b_i) - \eta_i^\top (y_i - b_i)
\]
is nonnegative.
While $x$ and $y$ stay close to $e$, Taylor's theorem in each player's own action gives $Q \asymp B + \|v\|^2$.
Moreover, $\|v\| \le C (\|h\| + \|r\|)$, since the best responses are Lipschitz continuous.

\paragraph{The derivatives of the two functions.}
We show that for every $\epsilon > 0$, there is a neighborhood of $e$ such that while $x$ and $y$ stay in it,
\begin{align}
    -\dot Q &\ge v^\top S v + c B - \epsilon \|v\|^2 - C \|r\| \|v\|, \label{eq:null:Q}\\
    -\dot W &\ge h^\top (F(y) - F(e)) - B - \epsilon \|h\| \|v\| - C \|r\| \|h\| . \label{eq:null:W}
\end{align}
The constants $c, C > 0$ do not depend on $\epsilon$, and for $Q$ we use the upper right derivative.

For \eqref{eq:null:Q}, we differentiate the maximum utilities with the envelope theorem.
By convexity and \eqref{eq:average}, the upper right derivative of $\psi_i(y_i)$ is at most $a_i [\psi_i(b_i) - \psi_i(y_i)]$.
The changes in the players' own actions therefore contribute at least
\[
    \sum_i a_i^2 B_i + \sum_i a_i v_i^\top \big[F_i(b_i, x_{-i}) - F_i(y_i, x_{-i})\big]
\]
to $-\dot Q$, and the changes in the other players' actions contribute
\[
    \sum_i \sum_{j \ne i} v_i^\top
    \Big[\int_0^1 D_j F_i(y_i + s (b_i - y_i), x_{-i}) \dd s\Big] (v_j - a_j r_j) .
\]
We can also write the second sum in the first expression as an integral of derivatives of $F_i$ along the segment from $y_i$ to $b_i$.
Replacing all derivatives of $F$ by their values at $e$ then gives \eqref{eq:null:Q}.

For \eqref{eq:null:W}, we use two inequalities for subgradients of $\psi_i$.
The first is for the subgradient $-F_i(e)$ at $e_i$, evaluated at $y_i$, and the second is for the subgradient $\eta_i$ at $b_i$, evaluated at $e_i$.
Adding them and summing over $i$ gives
\[
    \sum_i h_i^\top \big[F_i(b_i, x_{-i}) - F_i(e)\big] \le B .
\]
Since $b = y + T^{-1} v$ and $x = y + r$, we have $F_i(b_i, x_{-i}) = F_i(y) + D_i F_i(e) v_i / a_i$ up to an error of at most $\epsilon \|v\| + C \|r\|$.
Now \eqref{eq:null:W} follows, since $\dot W = h^\top D T^{-1} v$.

\paragraph{Combining the two functions.}
Let $V = W + K_0 Q$, where $K_0$ is so large that $K_0 c \ge 2$.
Then for every $\epsilon > 0$ there is a neighborhood of $e$ in which
\begin{equation}\label{eq:null:V}
\begin{split}
    -\dot V \ge {} & h^\top (F(y) - F(e)) + K_0 v^\top S v + B \\
    & {} - \epsilon (\|h\| + \|v\|) \|v\| - C (\|h\| + \|v\|) \|r\| .
\end{split}
\end{equation}
We claim that there are constants $K, c_0, C_0 > 0$ such that in a sufficiently small neighborhood of $e$,
\begin{equation}\label{eq:null:length}
    -\ddt \big(\sqrt V + K \sqrt Q\big) \ge c_0 \sqrt Q - C_0 \|r\| .
\end{equation}
Since $\|v\| \le C \sqrt Q$, integrating this inequality bounds the length of the path $y$.

Suppose first that $Q > 0$.
We divide \eqref{eq:null:V} by $2 \sqrt V$ and \eqref{eq:null:Q} by $2 \sqrt Q$.
The terms $h^\top (F(y) - F(e))$, $v^\top S v$, and $B$ are nonnegative, and $\sqrt V$ is at least a constant times $\|h\| + \|v\|$.
Hence
\[
    -\ddt \sqrt V \ge -C_1 \sqrt Q - C_2 \|r\| \quad\text{and}\quad
    -\ddt \sqrt Q \ge -C_3 \big(\epsilon \sqrt Q + \|r\|\big) .
\]
We now distinguish three cases, where $\delta > 0$ is a small constant.

\emph{Case 1.}
Suppose that $v^\top S v + B \ge \delta Q$.
Then \eqref{eq:null:Q} shows that for sufficiently small $\epsilon$, the derivative $-\ddt \sqrt Q$ is at least $c_\delta \sqrt Q - C_3 \|r\|$ for a constant $c_\delta > 0$.
Thus \eqref{eq:null:length} holds if $K$ is sufficiently large.

\emph{Case 2.}
Suppose that $\|r\| \ge \delta \sqrt Q$.
Then \eqref{eq:null:length} holds if $C_0$ is sufficiently large.

\emph{Case 3.}
Suppose that $v^\top S v + B < \delta Q$ and $\|r\| < \delta \sqrt Q$.
Then $\sqrt Q \asymp \|v\|$, so $\|r\|$ is small compared with $\|v\|$.
Since $\|v\| \le C (\|h\| + \|r\|)$, it follows that $\|v\| \le C \|h\|$ and $\sqrt V \asymp \|h\|$, uniformly for small $\delta$.
Moreover, $v^\top S v$ is small compared with $\|v\|^2$.
If $S$ is positive definite, this is impossible for small $\delta$.
Otherwise the kernel of $S$ is a line, and the angle between $v$ and this line is $O(\sqrt \delta)$.

Consider a small double cone around this line.
If $h$ lies outside the cone, then $h^\top (F(y) - F(e)) \ge c_2 \|h\|^2$ near $e$.
For small $\delta$ and $\epsilon$, \eqref{eq:null:V} then gives $-\dot V \ge c_3 \|h\| \|v\|$.
If $h$ lies inside the cone, then both $h$ and $v$ are almost parallel to the line.
Since $D T^{-1}$ is positive definite, it follows that $|\dot W| = |h^\top D T^{-1} v| \ge c_4 \|h\| \|v\|$.
By \eqref{eq:null:W}, however, $\dot W$ is at most $C (\delta + \epsilon) \|h\| \|v\|$.
For small $\delta$ and $\epsilon$, the derivative $\dot W$ must therefore be negative, so $-\dot W \ge c_4 \|h\| \|v\|$.
Adding $K_0$ times \eqref{eq:null:Q} loses at most half of this bound, so $-\dot V \ge c_4 \|h\| \|v\| / 2$.

Whether $h$ lies inside or outside the cone, dividing by $2 \sqrt V \asymp \|h\|$ shows that $-\ddt \sqrt V$ is at least a positive constant times $\sqrt Q$, and this constant does not depend on $K$.
By the bound on $-\ddt \sqrt Q$ above, \eqref{eq:null:length} holds if $\epsilon$ is sufficiently small, depending on $K$.
We can choose the constants in the following order: first the aperture of the cone, then $\delta$, then $K$, then $\epsilon$ and the neighborhood, and finally $C_0$.

It remains to consider a time $t$ with $Q(t) = 0$.
Then $y = b$ and $\dot x = -T r$ at this time.
By Lipschitz continuity, the profiles $x$ and $b(x)$ change by $O(s \|r(t)\|)$ during the next $s$ units of time.
To bound $Q(t + s)$, let $z$ and $w$ be two profiles of the actions of player $i$'s opponents near $e_{-i}$, and omit the index $i$.
By the optimality of $b(z)$ against $z$ and the bound on the mixed derivatives,
\begin{align*}
    u(b(w), w) - u(b(z), w)
    &\le [u(b(w), w) - u(b(z), w)] - [u(b(w), z) - u(b(z), z)] \\
    &\le C \|w - z\| \, \|b(w) - b(z)\| \le C' \|w - z\|^2 .
\end{align*}
The costs $\psi_i$ cancel in the first line.
Thus, against the opponents' actions at time $t + s$, every best response from the interval $[t, t + s]$ is worse than the best response at time $t + s$ by at most $O(s^2 \|r(t)\|^2)$.
By concavity, the same bound holds for $y_i(t + s)$, which is a weighted average of $y_i(t) = b_i(t)$ and these best responses by \eqref{eq:average}.
Hence $Q(t + s) = O(s^2 \|r(t)\|^2)$, and $y(t + s) - y(t) = O(s^2 \|r(t)\|)$.
Since $\sqrt V \le \sqrt W + \sqrt{K_0 Q}$, the upper right derivative of $\sqrt V + K \sqrt Q$ at time $t$ is at most a constant times $\|r(t)\|$, which proves \eqref{eq:null:length}.

\paragraph{Length and convergence.}
Let $y$ start at $e$.
Then $W = 0$ initially, and the bound on $u(b(w), w) - u(b(z), w)$ above, with $z = e_{-i}$ and $w = x_{-i}(0)$ for each player $i$, gives $Q \le C \|x(0) - e\|^2$ at time zero.
Moreover, $\|r(t)\| \le e^{-\amin t} \|x(0) - e\|$.
Integrating \eqref{eq:null:length} therefore gives
\[
    \sqrt{V(t)} + c_0 \int_0^t \sqrt{Q(s)} \dd s \le C \|x(0) - e\|
\]
as long as $x$ and $y$ stay in the neighborhood of $e$.
Since $\sqrt V$ is at least a constant times $\|y - e\|$, both paths stay in this neighborhood at all times if $x(0)$ is sufficiently close to $e$.
Thus $e$ is stable, and the integral of $\|v\|$ over all times is at most a constant times $\|x(0) - e\|$.
Since $\dot x = v - T r$, the same holds for the length of the trajectory.
In particular, the trajectory converges, and its limit is an equilibrium since the best responses are continuous near $e$.

If $y$ starts at $x(0)$ instead, then $r = 0$ and $Q = G_a(x)$, and integrating \eqref{eq:null:length} gives
\begin{equation}\label{eq:null:int}
    \int_0^\infty \sqrt{G_a(x(t))} \dd t
    \le C \Big(\|x(0) - e\| + \sqrt{G_a(x(0))}\Big) .
\end{equation}
In \cref{app:rates:null}, we use this bound to show that the Nash gap is $o(t^{-2})$ if $DF$ is locally Lipschitz.
\end{proof}

\subsection{Proof of Theorem~\ref{thm:spectrum}}\label{app:thm:spectrum:proof}
\begin{proof}
Condition (b) implies (a), since a sinusoidal trajectory does not converge.
We prove the rest in three steps.
First, if the Nash gap of some trajectory does not tend to zero, then (c) holds.
Second, (c) implies (b) with arbitrarily small amplitudes.
Third, if the Nash gap of a trajectory tends to zero, then the trajectory converges to a single equilibrium.
The first and the third step together show that (a) implies (c).

\paragraph{Notation.}
Write $\nabla c(x) = (\nabla c_i(x_i))_i$, $D(x) = \diag(D_i(x_i))$, $T = \diag(a_i I)$, and $\psi = \sum_i \psi_i$.
Along a trajectory, let $d = b - x$ and $v = \dot x = T d$.
By the optimality of the best responses, the vector $\eta = P(x) - \nabla c(b)$ satisfies $\eta_i \in \partial \psi_i(b_i)$ for every $i$.
Hence
\[
    B_i = \psi_i(x_i) - \psi_i(b_i) - \eta_i^\top (x_i - b_i)
\]
is nonnegative, and it vanishes if and only if $\eta_i$ is also a subgradient of $\psi_i$ at $x_i$.
Let $G = \sum_i a_i [u_i(b_i, x_{-i}) - u_i(x)]$ be the Nash gap with weights $a_i$.

\paragraph{The derivative of the Nash gap.}
In case (i), let $M = (A + A^\top) / 2$.
Then the monotonicity of $F$ is equivalent to $D(x) - M \succeq 0$ for all $x \in X$.
We show that
\begin{equation}\label{eq:agap:U10}
    \dot G \le -\sum_i a_i^2 B_i - J, \qquad
    J = \begin{cases}
        \displaystyle \int_0^1 v^\top [D(x + s d) - M] v \dd s & \text{in case (i)},\\[8pt]
        \displaystyle v^\top \ddt F(x(t)) & \text{in case (ii)}.
    \end{cases}
\end{equation}
Here and below, we understand inequalities for $\dot G$ as inequalities between the integrals over finite time intervals.
Since $F$ is monotone, $J \ge 0$ at almost every time in both cases, so $G$ is nonincreasing.

To verify \eqref{eq:agap:U10}, note that the maximum utility of player $i$ depends on the other players only through the vector $P_i(x_{-i})$.
Its gradient with respect to this vector is $b_i$, since the best response is unique, so its derivative in time is $b_i^\top \dot P_i$.
By convexity and \eqref{eq:average}, the upper right derivative of $\psi_i(x_i)$ is at most
\[
    a_i [\psi_i(b_i) - \psi_i(x_i)] = a_i (\eta_i^\top d_i - B_i) .
\]
Combining these two facts with the derivatives of the other terms of $u_i(x)$ gives
\[
    \dot G \le v^\top \dot P - \sum_i a_i^2 \big[d_i^\top (\nabla c_i(b_i) - \nabla c_i(x_i)) + B_i\big] .
\]
This is \eqref{eq:agap:U10} in both cases.

\paragraph{Equality in the monotonicity condition.}
We will use several times what equality in the monotonicity condition implies.
Suppose that two profiles $x$ and $y$ satisfy $(x - y)^\top (F(x) - F(y)) = 0$.
Then
\begin{equation}\label{eq:spectrum:flat}
    \nabla c(x) - \nabla c(y) = D(y) (x - y) .
\end{equation}
In case (ii), this holds for any two profiles, since $D$ is constant.
In case (i), $(x - y)^\top (F(x) - F(y))$ is the average of $(x - y)^\top [D(z) - M] (x - y)$ over the points $z$ of the segment between $x$ and $y$.
Since the matrices $D(z) - M$ are positive semidefinite, $D(z) (x - y) = M (x - y)$ for all these points, and both sides of \eqref{eq:spectrum:flat} equal $M (x - y)$.

In other words, in case (i) equality holds for $x$ and $y$ if and only if the convex function $c(x) - x^\top M x / 2$ has the same gradient at $x$ and $y$.
If this function has the same gradient at all points of some set, then it is affine on the convex hull of the set, and by the argument just given, its gradient is the same on the whole convex hull.

\paragraph{The limit set when the Nash gap stays positive.}
Suppose now that the Nash gap of some trajectory does not tend to zero, and let $\Omega$ be the limit set of this trajectory.
Since the gap is nonincreasing, it is constant and positive on $\Omega$.
Along every complete trajectory in $\Omega$, we therefore have $J = 0$ and $B_i = 0$ for all $i$ at almost every time by \eqref{eq:agap:U10}.
Since the functions $B_i$ are continuous, they are zero at all times, so $\eta(x) \in \partial \psi(x)$ for every $x \in \Omega$.
Moreover,
\begin{equation}\label{eq:spectrum:chord}
    D(x) d = \nabla c(b) - \nabla c(x) = -F(x) - \eta .
\end{equation}
The second equality follows from the definition of $\eta$, and for quadratic costs the first is immediate.
In case (i), $J$ is continuous as well, and $J = 0$ implies that $D(x + s d) v = M v$ for all $s \in [0, 1]$.
Hence $D(x + s d) d$ does not depend on $s$, and integrating over $s$ gives the first equality.

Fix a Nash equilibrium $e$, and consider the function
\[
    W(x) = \sum_i \frac{1}{a_i} \big[c_i(e_i) - c_i(x_i) - \nabla c_i(x_i)^\top (e_i - x_i)\big]
\]
on $\Omega$.
Along a complete trajectory in $\Omega$, \eqref{eq:spectrum:chord} gives
\[
    \dot W = (x - e)^\top D(x) d
    = -(x - e)^\top (F(x) - F(e)) - (x - e)^\top (\eta + F(e)) \le 0 .
\]
The first product is nonnegative by monotonicity, and the second is nonnegative since $\eta \in \partial \psi(x)$ and $-F(e) \in \partial \psi(e)$.
Take a complete trajectory in $\Omega$ through a point at which $W$ attains its minimum over $\Omega$, and let $K$ be its limit set.
Then $W$ equals this minimum on $K$, so both products vanish at every $x \in K$.

This has two consequences.
For each player $i$, let $H_i$ be the convex hull of $e_i$ and all actions that player $i$ takes in $K$.
First, the second product vanishes separately for each player.
Hence $\psi_i$ agrees at all actions in $K$ with the affine function that supports it at $e_i$ and has slope $-F_i(e)$, and by convexity it agrees with this function on $H_i$.
Second, the first product vanishes.
By the argument on equality in the monotonicity condition above,
\begin{equation}\label{eq:spectrum:affine}
    \nabla c(x) - \nabla c(e) = D^0 (x - e) \quad \text{for all } x \in \prod_i H_i,
    \qquad \text{where } D^0 = D(e) .
\end{equation}
Indeed, in case (i) this holds on the convex hull of $K \cup \{e\}$, and the block of player $i$ depends only on $x_i$.
Since $c_i + \psi_i$ is strictly convex and $\psi_i$ is affine on $H_i$, it also follows that the matrix $D^0_i$ is positive definite on the span of the differences of points in $H_i$.

\paragraph{Motion in the set $K$.}
Differentiating \eqref{eq:spectrum:affine} along a complete trajectory in $K$ gives $D(x) v = D^0 v$, so \eqref{eq:spectrum:chord} becomes
\begin{equation}\label{eq:spectrum:motion}
    D^0 T^{-1} \dot x = -F(x) - \eta .
\end{equation}
On the differences of points in $K$, the matrix $D^0 T^{-1}$ defines an inner product.
Let $\|w\|_0^2 = w^\top D^0 T^{-1} w$ be the corresponding norm.
Any two complete trajectories $x$ and $y$ in $K$ satisfy
\begin{equation}\label{eq:agap:U12}
    \frac12 \ddt \|x - y\|_0^2
    = -(x - y)^\top (F(x) - F(y)) - (x - y)^\top (\eta(x) - \eta(y)) \le 0 .
\end{equation}
Hence for every $s > 0$ there is a map from $K$ to $K$ that sends each point to its position after time $s$.
This map is onto and does not increase distances.

Such a map on a compact metric space preserves all distances.
To see this, note that by the Arzel\`a--Ascoli theorem, some two iterates of the map are uniformly as close as we like, and since the map is onto, some iterate is then uniformly close to the identity.
If the map decreased the distance between two points, then all iterates would keep the distance between their images bounded away from the original distance, a contradiction.

Therefore both products in \eqref{eq:agap:U12} vanish for any two points of $K$.
In particular, for every $x \in K$, the vector $\eta_i(x)$ is a subgradient of $\psi_i$ at every action that player $i$ takes in $K$, since the corresponding inequalities for the two subgradients must be equalities.
Moreover, a map that preserves the distances between the points of $K$ extends uniquely to an affine isometry of the affine hull of $K$.
The maps above therefore extend to a continuous group of affine isometries.
All of them fix the center of the smallest ball that contains $K$, so relative to this center they are orthogonal maps.
Their generator is skew-symmetric in the inner product above, and every trajectory in $K$ is the sum of a constant and finitely many sinusoids.
Since $G > 0$ on $K$, the trajectories in $K$ are not constant, so a component of some frequency $\omega > 0$ occurs.

\paragraph{Averages of trajectories.}
We next show that \eqref{eq:spectrum:motion} leads to a similar condition for averages.
Let $\bar x$ be a weighted average of points $x$ of $K$, and denote by $\overline{F(x)}$ and $\bar \eta$ the averages of $F(x)$ and $\eta(x)$ with the same weights.
Since $(x - y)^\top (F(x) - F(y)) = 0$ for any two points of $K$, every $y \in X$ satisfies
\[
    (y - \bar x)^\top \big(F(y) - \overline{F(x)}\big)
    = \overline{(y - x)^\top (F(y) - F(x))} \ge 0 .
\]
Letting $y$ tend to $\bar x$ along a segment, we see that $r = \overline{F(x)} - F(\bar x)$ lies in the normal cone of $X$ at $\bar x$.
Moreover, each $\eta(x)$ is a subgradient of $\psi$ at every point of $K$, and hence also at $\bar x$, so $\bar \eta \in \partial \psi(\bar x)$.
Since $\psi$ is infinite outside $X$, it follows that $\bar \eta + r \in \partial \psi(\bar x)$.

We apply this to averages of time translates of a trajectory in $K$.
If $\bar x(t)$ is such an average, then averaging \eqref{eq:spectrum:motion} gives
\[
    -F(\bar x) - D^0 T^{-1} \dot{\bar x} = \bar \eta + r \in \partial \psi(\bar x) .
\]
By continuity, the left side is also a subgradient at $\bar x$ for limits of such averages.

Now take a trajectory $x(t)$ in $K$ with a component of frequency $\omega$, and average the translates $x(t + s)$ over $s \in [0, R]$ with weights proportional to $1 + \cos(\omega s)$.
As $R \to \infty$, only the constant and half of the component of frequency $\omega$ remain.
The cosine and sine coefficients of this component are orthogonal and have equal length in the norm $\|\cdot\|_0$, since the generator is skew-symmetric.
In particular, they are linearly independent, so the averaged trajectory moves along an ellipse.
Let $x^0$, $x^1$, and $x^2$ be three points on it that are a third of a period apart.
The velocity at $x^j$ is $\omega / \sqrt 3$ times $x^{j + 1} - x^{j - 1}$.
By \eqref{eq:spectrum:affine}, the matrices $D_i(x_i^0)$ and $D_i^0$ agree on the differences of points in $H_i$.
Thus the three points satisfy \eqref{eq:spectrum:three} with $\lambda = \omega / \sqrt 3$, and (c) holds.

\paragraph{From three profiles to a sinusoidal trajectory.}
Suppose now that (c) holds.
Let $\zeta^j$ be the vectors of subgradients in \eqref{eq:spectrum:three}, let $m$ be the centroid of the three profiles, and let $\Delta_i$ be the triangle spanned by $x_i^0$, $x_i^1$, and $x_i^2$, which can be degenerate.
As shown in \cref{sec:gap:monotone}, monotonicity holds with equality for each pair of the three profiles, separately for $F$ and for the subgradients of every player.
Hence each $\zeta_i^j$ is a subgradient of $\psi_i$ at every point of $\Delta_i$.
By the argument on equality in the monotonicity condition above, $\nabla c_i$ is affine on $\Delta_i$ with derivative $D_i(x_i^0)$ along $\Delta_i$.

There is a unique linear map $L$ on the span of the differences of the three profiles with $L (x^j - m) = \lambda (x^{j + 1} - x^{j - 1})$ for every $j$, since both sides sum to zero over $j$.
It satisfies $L^2 = -3 \lambda^2 I$, so the solutions of $\dot x = L (x - m)$ move along ellipses around $m$.
We show that every sufficiently small solution is a trajectory of the best-response dynamics, i.e., that $b = x + T^{-1} \dot x$ is the profile of best responses to $x$.

If the ellipse is sufficiently small, then $x$ lies in the relative interior of the triangle spanned by the three profiles, and $b_i \in \Delta_i$ for every $i$.
Write $x$ as a convex combination of the three profiles, and average \eqref{eq:spectrum:three} with the same weights.
Since $L$ is linear, this gives
\[
    -\overline{F(x^j)} - D(x^0) T^{-1} \dot x = \bar \zeta ,
\]
where the bars denote the averages.
As for the averages of trajectories above, $r = \overline{F(x^j)} - F(x)$ lies in the normal cone of $X$ at $x$.
Since $x_i$ lies in the relative interior of $\Delta_i$, the vector $r_i$ is orthogonal to the differences of points in $\Delta_i$, so $r_i$ also lies in the normal cone of $X_i$ at $b_i$.
Moreover, $\nabla c(b) = \nabla c(x) + D(x^0) T^{-1} \dot x$.
Therefore
\[
    P(x) - \nabla c(b) = -F(x) - D(x^0) T^{-1} \dot x = \bar \zeta + r \in \partial \psi(b) ,
\]
and since the utilities are concave in the players' own actions, $b$ is the profile of best responses to $x$.
The same argument with $x = m$ and velocity zero shows that $m$ is a Nash equilibrium.
This proves (b) with arbitrarily small amplitudes.

\paragraph{When the Nash gap tends to zero.}
Consider finally a trajectory whose Nash gap tends to zero, so that every limit point is an equilibrium.
Fix a limit point $e$, let $\eta^e = -F(e)$, and write $h = x - e$.
We add the inequality for the subgradient $\eta_i$ of $\psi_i$ at $b_i$, evaluated at $e_i$, and the inequality for the subgradient $\eta_i^e$ at $e_i$, evaluated at $x_i$.
This gives
\begin{equation}\label{eq:spectrum:two}
    h_i^\top (\eta_i - \eta_i^e) \ge -B_i .
\end{equation}
We will construct a continuous function $V_e$ with $V_e(e) = 0$ such that $V_e + k G$ is nonincreasing along the trajectory for some constant $k$, and such that $V_e(e') > 0$ for every other equilibrium $e'$.
Since $e$ is a limit point, $V_e + k G$ then tends to zero.
Since $G$ also tends to zero, $V_e$ vanishes at every limit point, and hence $e$ is the only one.

In case (ii), we take $V_e = \frac12 h^\top D T^{-1} h$.
Since $D d = -F(x) - \eta$, the monotonicity of $F$ and \eqref{eq:spectrum:two} give
\[
    \dot V_e = h^\top D d = -h^\top (F(x) - F(e)) - h^\top (\eta - \eta^e) \le \sum_i B_i .
\]
By \eqref{eq:agap:U10}, $V_e + k G$ is nonincreasing for $k \ge \max_i a_i^{-2}$.
Let $e' \ne e$ be another equilibrium.
Then $F(e) + \eta^e = F(e') + \eta^{e'} = 0$, so monotonicity holds with equality for $e$ and $e'$, separately for $F$ and for the subgradients of every player.
Hence $\psi_i$ is affine between $e_i$ and $e'_i$.
Since $c_i + \psi_i$ is strictly convex, $(e'_i - e_i)^\top D_i (e'_i - e_i) > 0$ whenever $e'_i \ne e_i$, and therefore $V_e(e') > 0$.

\paragraph{Costs that are not quadratic.}
It remains to construct $V_e$ in case (i).
In this case, summing \eqref{eq:spectrum:two} over the players gives
\begin{equation}\label{eq:spectrum:support}
    h^\top [\nabla c(b) - \nabla c(e)] - h^\top M h \le \sum_i B_i .
\end{equation}
We will construct $V_e$ such that for a constant $K_2$,
\begin{equation}\label{eq:spectrum:goal}
    \dot V_e \le K_2 J + h^\top [\nabla c(b) - \nabla c(e)] - h^\top M h .
\end{equation}
Then $V_e + k G$ is nonincreasing for $k \ge \max\{K_2, \max_i a_i^{-2}\}$ by \eqref{eq:agap:U10} and \eqref{eq:spectrum:support}.

To prove \eqref{eq:spectrum:goal}, we need lower bounds on the differences of the gradients $\nabla c_i$, and we can only use that $D(y) - M \succeq 0$ at every profile $y$.
This condition couples the players, so we have to apply it to one displacement vector for all of them.
However, the displacements $b_i - e_i = h_i + \tau_i v_i$, where $\tau_i = 1 / a_i$, involve a different multiple of the velocity for each player.
We therefore apply the condition to the vectors $h + L v$ for a range of numbers $L$ and average over $L$.
For each player, we use that $h_i + L v_i$ is parallel to $b_i - y_i$ for a suitable point $y_i$ between $e_i$ and $x_i$.

\emph{One value of $L$.}
For $y, z \in X_i$, let
\[
    C_i(z, y) = c_i(z) - c_i(y) - \nabla c_i(y)^\top (z - y), \qquad
    m_i(w) = \min_{y \in X_i} w^\top D_i(y) w .
\]
Then $C_i(z, y) \ge m_i(z - y) / 2$.
Moreover, $\sum_i m_i(w_i) \ge w^\top M w$ for every vector $w$, since $X$ is a product and we can choose the minimizers of all players simultaneously.
Let $\Lambda = \max_i \tau_i$ and $L \ge \Lambda$, and let
\[
    u_i = \tau_i / L, \qquad y_i = x_i - u_i h_i .
\]
Since $0 < u_i \le 1$, the point $y_i$ lies between $e_i$ and $x_i$, and $b_i - y_i = u_i (h_i + L v_i)$.
Hence
\begin{equation}\label{eq:spectrum:chords}
    \tfrac12 (h + L v)^\top M (h + L v) \le \tfrac12 \sum_i u_i^{-2} m_i(b_i - y_i) ,
\end{equation}
and we can bound $m_i(b_i - y_i) / 2$ from above either by $C_i(b_i, y_i)$ or by $C_i(y_i, b_i)$.
We split both of these quantities at $x_i$, which gives
\begin{align}
    C_i(b_i, y_i) &= C_i(x_i, y_i) + C_i(b_i, x_i) + d_i^\top [\nabla c_i(x_i) - \nabla c_i(y_i)], \label{eq:spectrum:chord1}\\
    C_i(y_i, b_i) &= C_i(y_i, x_i) + C_i(x_i, b_i) + u_i h_i^\top [\nabla c_i(b_i) - \nabla c_i(x_i)] . \label{eq:spectrum:chord2}
\end{align}
The last term of \eqref{eq:spectrum:chord1} is a derivative in time up to a factor, as we show below.
The last term of \eqref{eq:spectrum:chord2} is not, but it is part of the right side of \eqref{eq:spectrum:goal}, where it has the coefficient one.
We therefore use \eqref{eq:spectrum:chord2} just often enough to obtain this coefficient.

\emph{Averaging over $L$.}
Let $\tau_* = \min_i \tau_i$, $R = \Lambda e^{\Lambda / \tau_*}$, and $R_i = R e^{-\tau_i / \tau_*}$, so that $\Lambda \le R_i < R$.
We integrate \eqref{eq:spectrum:chords} over $L \in [\Lambda, R]$ with respect to the measure $\dd \mu(L) = \tau_* L^{-2} \dd L$.
For player $i$, we use $C_i(b_i, y_i)$ if $L < R_i$ and $C_i(y_i, b_i)$ if $L \ge R_i$.
The measure satisfies
\[
    \int_\Lambda^R L \dd \mu = \Lambda, \qquad \int_{R_i}^R L \dd \mu = \tau_i .
\]
Write $p = \int_\Lambda^R \dd \mu$ and $K_2 = \int_\Lambda^R L^2 \dd \mu$.
Then the left side of \eqref{eq:spectrum:chords} integrates to
\begin{equation}\label{eq:spectrum:left}
    \frac p2 h^\top M h + \Lambda h^\top M v + \frac{K_2}{2} v^\top M v .
\end{equation}
On the right side, we consider the three terms of \eqref{eq:spectrum:chord1} and \eqref{eq:spectrum:chord2} in turn.

\emph{The first terms.}
After multiplication by $u_i^{-2}$, integration, and summation over $i$, the terms $C_i(x_i, y_i)$ and $C_i(y_i, x_i)$ contribute at most
\begin{equation}\label{eq:spectrum:hess}
    h^\top [\nabla c(x) - \nabla c(e)] - \Big(1 - \frac p2\Big) h^\top M h .
\end{equation}
To show this, we write both terms as integrals of $h_i^\top D_i(x_i - s h_i) h_i$ over $s$.
The total weight of this quantity at $s \in [0, 1]$ is
\[
    \kappa_i(s) = \int_{s \le u_i} \frac{1}{u_i}
    \Big[\frac{s}{u_i} \mathbf 1_{L < R_i} + \Big(1 - \frac{s}{u_i}\Big) \mathbf 1_{L \ge R_i}\Big] \dd \mu(L) .
\]
For each $L$, the integral of the integrand over $s$ is $1 / 2$, so $\int_0^1 \kappa_i(s) \dd s = p / 2$.
We show below that $\kappa_i(s) \le 1$.
Since $h_i^\top [\nabla c_i(x_i) - \nabla c_i(e_i)]$ is the integral of $h_i^\top D_i(x_i - s h_i) h_i$ with weight one, the difference between it and the contribution of player $i$ is at least
\[
    \int_0^1 (1 - \kappa_i(s)) \, m_i(h_i) \dd s = \Big(1 - \frac p2\Big) m_i(h_i) .
\]
Summing over $i$ and using $\sum_i m_i(h_i) \ge h^\top M h$ proves \eqref{eq:spectrum:hess}.

To show that $\kappa_i(s) \le 1$, let $\ell = \min\{R, \tau_i / s\}$, so that the condition $s \le u_i$ becomes $L \le \ell$.
The weight vanishes for $\ell < \Lambda$.
For $\Lambda \le \ell \le R_i$, it equals $\tau_* (1 - \Lambda / \ell) / \tau_i \le 1$.
For $R_i \le \ell < R$, it equals
\[
    \frac{\tau_*}{\tau_i} \Big[\log \frac{\ell}{R_i} - 1 + \frac{2 R_i - \Lambda}{\ell}\Big] .
\]
As a function of $\ell$, this expression first decreases and then increases, so its supremum is its value at $\ell = R_i$ or its limit as $\ell \to R$.
At $\ell = R_i$ it is at most one, as before, and as $\ell \to R$ it tends to a value of at most one, since $\log(R / R_i) = \tau_i / \tau_*$ and $2 R_i \le 2 R / e < R$.
Finally, for $s \le \tau_i / R$, the weight is an affine function of $s$ that equals one at $s = 0$ and, by continuity, is at most one at $s = \tau_i / R$.

\emph{The second terms.}
Since $d_i = \tau_i v_i$, we have $u_i^{-2} C_i(b_i, x_i) = L^2 \int_0^1 (1 - s) v_i^\top D_i(x_i + s d_i) v_i \dd s$, and the corresponding formula for $C_i(x_i, b_i)$ has the weight $s$ instead of $1 - s$.
In both cases, the integral is at most
\[
    \int_0^1 v_i^\top D_i(x_i + s d_i) v_i \dd s - \tfrac12 m_i(v_i) ,
\]
since the weights are at most one and have integral $1 / 2$.
Summing over $i$ and using $\sum_i m_i(v_i) \ge v^\top M v$ and the definition of $J$, we see that the second terms contribute at most $K_2 (J + v^\top M v / 2)$.

\emph{The third terms.}
For $0 < u < 1$, let
\[
    \Theta_i(x_i, u) = \frac1u \Big[C_i(x_i, e_i) - \frac{C_i(x_i - u h_i, e_i)}{1 - u}\Big] ,
\]
and let $\Theta_i(x_i, 1) = C_i(x_i, e_i)$.
The gradient of $\Theta_i(x_i, u)$ in $x_i$ is $[\nabla c_i(x_i) - \nabla c_i(x_i - u h_i)] / u$.
Since $d_i = \tau_i v_i$, the last term of \eqref{eq:spectrum:chord1} therefore satisfies
\[
    u_i^{-2} d_i^\top [\nabla c_i(x_i) - \nabla c_i(y_i)] = L \ddt \Theta_i(x_i, \tau_i / L) .
\]
We can now define
\[
    V_e(x) = \frac{\Lambda}{2} h^\top M h
    - \sum_i \int_\Lambda^{R_i} L \, \Theta_i(x_i, \tau_i / L) \dd \mu(L) .
\]
The last term of \eqref{eq:spectrum:chord2}, multiplied by $u_i^{-2}$ and integrated over $L \ge R_i$, is $h_i^\top [\nabla c_i(b_i) - \nabla c_i(x_i)]$, since $\int_{R_i}^R L \dd \mu = \tau_i$.
Thus the third terms contribute
\[
    \Lambda h^\top M v - \dot V_e + h^\top [\nabla c(b) - \nabla c(x)] .
\]

We combine the bounds on the three groups of terms with \eqref{eq:spectrum:left}.
The terms $\Lambda h^\top M v$ and $K_2 v^\top M v / 2$ cancel, and we obtain \eqref{eq:spectrum:goal}.

\emph{Other equilibria.}
Let $e' \ne e$ be another equilibrium, and let $h = e' - e$.
As in case (ii), $\psi_i$ is affine between $e_i$ and $e'_i$, and monotonicity holds with equality for $e$ and $e'$.
By \eqref{eq:spectrum:flat} and the remark after it, $\nabla c_i$ is affine on the segment between $e_i$ and $e'_i$, with derivative $D_i(e_i)$ in this direction, and $h^\top M h = \sum_i h_i^\top D_i(e_i) h_i$.
Hence $C_i(e_i + \theta h_i, e_i) = \theta^2 h_i^\top D_i(e_i) h_i / 2$ for $\theta \in [0, 1]$, so $\Theta_i(e'_i, u) = h_i^\top D_i(e_i) h_i / 2$ for every $u$.
Since $\int_\Lambda^{R_i} L \dd \mu = \Lambda - \tau_i$, it follows that
\[
    V_e(e') = \frac12 \sum_i \tau_i h_i^\top D_i(e_i) h_i > 0 ,
\]
where the last inequality again uses the strict convexity of $c_i + \psi_i$.
This completes the proof.
\end{proof}

\subsection{Games with Given Interaction Matrices}\label{app:subspaces}

The conditions in \cref{thm:spectrum} apply to a given game.
We now fix only the interactions, the quadratic costs, and the speeds, and we ask when every game with these interactions and costs converges to a point.
The answer is the condition on subspaces that we mentioned in \cref{sec:gap:monotone}.

\begin{proposition}\label[proposition]{prop:subspaces}
Fix compact convex action sets with nonempty interiors, positive speeds, an interaction matrix $A$ with zero diagonal blocks, and a block diagonal, positive definite matrix $D = \diag(D_i)$ that satisfy \eqref{eq:weak}.
Consider all games with utilities~\eqref{eq:spectrum:utility} in which $P(x) = q + A x$ and $c_i(x_i) = x_i^\top D_i x_i / 2$, for any vector $q$ and any continuous convex functions $\psi_i$.
Every trajectory of every such game converges to a point if and only if there are no $\omega > 0$, real subspaces $E_i$ of dimension at most two, some of which may be zero, and complex vector $h \ne 0$ with $h_i \in E_i + \ii E_i$ for every $i$ such that
\begin{equation}\label{eq:agap:U15}
    \Pi_i [(A - D) h]_i = \ii \omega \Pi_i D_i h_i / a_i
    \qquad\text{for all } i ,
\end{equation}
where $\Pi_i$ is the orthogonal projection onto $E_i$.
In particular, every trajectory converges to a point if the skew-symmetric part of $A$ vanishes as a bilinear form on the kernel of the matrix $Q$ in \eqref{eq:weak}.
\end{proposition}

The last condition does not depend on the speeds.

\begin{proof}
Suppose first that some trajectory of such a game does not converge to a point.
By \cref{thm:spectrum}, there is a sinusoidal trajectory.
Let $T = \diag(a_i I)$, and write this trajectory and its best responses as
\begin{equation}\label{eq:agap:U14}
    x(t) = \bar x + \operatorname{Re}(h e^{\ii \omega t}), \qquad
    b(t) = \bar x + \operatorname{Re}\big((I + \ii \omega T^{-1}) h e^{\ii \omega t}\big) .
\end{equation}
Let $E_i$ be the span of the differences of the actions that player $i$ takes along the trajectory, i.e., the span of $\operatorname{Re} h_i$ and $\operatorname{Im} h_i$.
By monotonicity, the Nash gap with weights $a_i$ is nonincreasing, and since the trajectory is periodic, it is constant.
As in the proof of \cref{thm:spectrum}, it follows that at every time, the vector $\eta_i = [q + A x - D b]_i$ is a subgradient of $\psi_i$ at the current action $x_i$.
We now compare the trajectory with the same trajectory shifted in time.
Since the costs are quadratic, \eqref{eq:spectrum:motion} holds with $D^0 = D$, so \eqref{eq:agap:U12} applies to these two trajectories.
Their distance is periodic and nonincreasing, so it is constant, and both products in \eqref{eq:agap:U12} vanish.
Hence every vector $\eta_i$ along the trajectory is a subgradient of $\psi_i$ at all the actions that player $i$ takes along the trajectory.
Hence $\Pi_i \eta_i$ is constant, and its component of frequency $\omega$ vanishes, which is \eqref{eq:agap:U15}.

Conversely, suppose that $\omega$, the subspaces $E_i$, and $h$ satisfy \eqref{eq:agap:U15}.
Fix a point $\bar x$ in the interior of the action sets, and let $q = (D - A) \bar x$ and $\psi_i(x_i) = \rho \dist(x_i, \bar x_i + E_i)$ with $\rho > 0$.
We scale $h$ so that it is small, and consider \eqref{eq:agap:U14}.
Then $x_i$ and $b_i$ lie in $\bar x_i + E_i$.
By \eqref{eq:agap:U15}, the vector $[q + A x - D b]_i$ is orthogonal to $E_i$, and for small $h$ its norm is at most $\rho$.
It is therefore a subgradient of $\psi_i$ at $b_i$, so $b_i$ is the best response of player $i$.
Thus \eqref{eq:agap:U14} is a trajectory that does not converge.

For the last statement, suppose that $h$ satisfies \eqref{eq:agap:U15}.
We multiply the $i$th equation by the conjugate transpose of $h_i$ and sum over $i$, which gives $h^* (A - D) h = \ii \omega h^* D T^{-1} h$.
The real part shows that $h^* Q h = 0$, so the real and imaginary parts of $h$ lie in the kernel of $Q$.
If the skew-symmetric part of $A$ vanishes on this kernel as a bilinear form, then the imaginary part of $h^* A h$ is zero.
This contradicts $\omega h^* D T^{-1} h > 0$.
\end{proof}

\subsection{Proof of Corollary~\ref{cor:graph}}\label{app:cor:graph:proof}
\begin{proof}
We use \cref{prop:subspaces}.
Let $T = \diag(a_i)$, $B = (A + A^\top) / 2$, and $K = (A - A^\top) / 2$.
With scalar actions, each subspace $E_i$ is either zero or the whole line, so we can drop the projections in \eqref{eq:agap:U15} if we restrict all matrices to the indices $i$ with $E_i \ne 0$.
As in the proof of \cref{prop:subspaces}, a solution $h$ then satisfies $(D - B) h = 0$, and hence $K h = \ii \omega T^{-1} D h$.

We first show that there is no solution on a bipartite graph.
On such a graph, we reverse the signs of the actions of the players on one side.
Then all off-diagonal entries of $A$ are nonnegative, so an entry of $B$ vanishes only if both corresponding entries of $A$ vanish.
On each connected component of the graph of nonzero entries of $B$, the kernel of $D - B$ has dimension at most one, by the Perron--Frobenius theorem applied to $D^{-1/2} B D^{-1/2}$, whose largest eigenvalue is at most one by \eqref{eq:weak}.
Since $K$ also vanishes between different components, a solution $h$ would be a complex multiple of a real vector $v$ on each component, and $K v = \ii \omega T^{-1} D v$ is impossible for real $v \ne 0$ and $\omega > 0$.

Conversely, suppose that the graph contains a cycle of odd length $k$, and index its vertices cyclically by $1, \ldots, k$.
We construct matrices $D$, $B$, and $K$ on this cycle for which \eqref{eq:agap:U15} has a solution.
Choose positive numbers $u_i$ with $u_{i - 1} u_i = 1 / a_i$ for every $i$.
Such numbers exist, since the logarithms of the $u_i$ solve a linear system whose matrix is invertible for a cycle of odd length.
Choose $\rho > 0$ such that the angles $\theta_i = \arctan(\rho u_i)$ sum to $\pi$.
Let $h$ be the complex vector with $h_1 = 1$ in which each entry $h_{i + 1}$ is obtained by rotating $h_i$ through the angle $\theta_i$.
Since the angles sum to $\pi$, rotating $h_k$ through $\theta_k$ gives $-h_1$.
Let $\epsilon_i = 1$ for every edge $\{i, i + 1\}$ of the cycle except the closing edge $\{k, 1\}$, for which $\epsilon_k = -1$, and define
\[
    D_i = \cot \theta_{i - 1} + \cot \theta_i, \quad
    B_{i, i + 1} = \epsilon_i \csc \theta_i, \quad
    K_{i, i + 1} = \epsilon_i \rho^{-2} \sec \theta_i .
\]
We extend $B$ to a symmetric and $K$ to a skew-symmetric matrix, and all remaining entries are zero.
A direct computation in each row gives $(B h)_i / h_i = D_i$ and $(K h)_i / h_i = \ii \rho^{-2} (\tan \theta_{i - 1} + \tan \theta_i) = \ii D_i / a_i$.
Hence $(D - B) h = 0$ and $K h = \ii T^{-1} D h$.
Since $A = B + K$, the vector $h$ satisfies \eqref{eq:agap:U15} with $\omega = 1$, where $E_i$ is the whole line for the vertices of the cycle and zero for the other vertices.

To see that $D - B \succeq 0$, take any real vector $x$.
The angles $\theta_i$ partition $[0, \pi]$ into consecutive intervals.
Let $f$ be the function that takes the values $x_1, \ldots, x_k$ at the successive partition points, ends at $-x_1$ at $\pi$, and solves $f'' = -f$ on each interval.
Integration by parts gives
\[
    x^\top (D - B) x = \int_0^\pi \big((f')^2 - f^2\big) \dd t ,
\]
and the right side is nonnegative by Wirtinger's inequality, since $f$ extends antiperiodically to a function of period $2 \pi$ with mean zero.
Reversing the signs of the actions at alternate vertices of the cycle, starting from vertex $1$, makes every entry of $B$ on the cycle negative.
If we then multiply $K$ by a sufficiently small positive number, the entries of $B + K$ are negative in both directions on every edge of the cycle, so the actions of neighbors are strategic substitutes.
This only changes the frequency $\omega$.
The players outside the cycle have quadratic costs and no interactions.
With $q = 0$, $\psi = 0$, and action sets that are intervals around zero, the resulting game has sinusoidal trajectories of small amplitude along which all best responses are interior.
\end{proof}

\section{Spherical Inversion and Contests}\label{app:inv}

\subsection{Proof of Theorem~\ref{thm:inv}}\label{app:thm:inv:proof}
\begin{proof}
We use the notation of \cref{sec:inv:slopes} and consider times after $t_0$, so that $S$ is bounded away from zero, $s_i(t) \in I_i$ for every player $i$, and each player follows the best response $b_i(s_i(t))$ at almost every time.

\paragraph{The functions $E_i$.}
As in \cref{sec:inv:slopes}, we extend $b_i$ by constants outside $I_i$.
The extension satisfies both conditions in \eqref{eq:slopes} for positive arguments.
For $p > 1$ the argument $S (1 - p)$ is negative, so the extended value of $b_i$ is constant, and $w$ is again nonincreasing in both coordinates.
Let $\|b_i\|_\infty$ be the largest value of the extended function.
The integrands in \eqref{eq:energy} are at most $\|b_i\|_\infty e^{-\xi - h}$ for $h \ge 0$ and at most $p e^h$ for $h \le 0$.
Hence $E_i$ is finite and continuous, also at $p = 0$, where the second bound vanishes.
If $w_{h_*} = 0$ for some $h_*$, monotonicity gives $E_i = \int_0^{h_*} w_h \dd h$.
In particular, $E_i = 0$ if and only if $w_0 = 0$.

\paragraph{The derivative of $\Phi$.}
Shifting both logarithmic coordinates by $k$ changes the two integrals in \eqref{eq:energy} by $-\int_0^k [w_h]_+ \dd h$ and $\int_0^k [-w_h]_+ \dd h$, respectively.
Shifting only $\zeta$ by $k$ changes each integral by an amount between zero and the change caused by the common shift, by the monotonicity of $w$ in $\zeta$, and the same holds for $\xi$.
In particular, $E_i$ is locally Lipschitz in $(\xi, \zeta)$, even if $b_i$ has unbounded slope near zero.
For increments $\Delta \xi$ and $\Delta \zeta$, we first shift both coordinates by $\Delta \xi$ and then shift $\zeta$ alone by $\Delta \zeta - \Delta \xi$.
Since at most one of the two integrals has a nonzero first-order change, and both have zero first-order change if $w_0 = 0$, the continuity of $w$ gives
\[
    \Delta E_i = -w_0 [(1 - \beta_i) \Delta \xi + \beta_i \Delta \zeta] + o(|\Delta \xi| + |\Delta \zeta|)
\]
for some $\beta_i \in [0, 1]$.
At almost every time at which the trajectory is differentiable, we take a convergent subsequence of these coefficients as the increments tend to zero.
Since $a_i w_0 = d_i / S$, $\dot \xi = Z / S$, and $\dot \zeta = d_i / x_i - Z / S$, this gives \eqref{eq:square:one}, and summing over the players gives \eqref{eq:squares} for $\Phi = \sum_i a_i E_i$.
This argument does not require the best responses to be differentiable.
If $x_i = 0$ on a time interval, then $b_i(s_i) = 0$ there, so $E_i = 0$ on this interval.
A positive action stays positive by \eqref{eq:average}, so each action changes from zero to positive at most once, and since $\Phi$ is continuous, it is nonincreasing after time $t_0$.

\paragraph{Every limit point is a fixed point.}
Consider a complete trajectory in the limit set.
Along it $\Phi$ is constant, and both sums in \eqref{eq:squares} vanish at almost every time.
Suppose that $Z \ne 0$ at some time, and consider a maximal open time interval that contains this time and on which $Z \ne 0$.
On this interval, the second sum forces $\beta_i = 1$ for every $i$ with $p_i > 0$, and the first sum then gives $d_i = p_i Z$ for every $i$, so all shares are constant.
At fixed shares,
\[
    \ddt \log S = \sum_i a_i \left[\frac{b_i(S (1 - p_i))}{S} - p_i\right]
\]
is a nonincreasing function of $S$ by \eqref{eq:slopes}.
Going backward in time from a point of the interval, the magnitude of this derivative therefore does not decrease.
This contradicts either the bounds on $S$ on the limit set, if the interval extends to $-\infty$, or the fact that $Z = 0$ at its left endpoint.
Thus $S$ is constant along the complete trajectory.
Each $x_i$ then satisfies the scalar equation $\dot x_i = a_i [b_i(S - x_i) - x_i]$, whose right side is nonincreasing in $x_i$ by the first condition in \eqref{eq:slopes}.
The same argument backward in time shows that $x_i$ is constant.
Since every limit point lies on such a complete trajectory, every limit point is a fixed point of the dynamics.

\paragraph{Convergence to a single fixed point.}
If all limit points have the same total $S$, the trajectory converges by \cref{lem:total}.
It remains to rule out limit points with different totals.
Recall that $w(\xi, \zeta) = b_i(S (1 - p)) / S - p$ is nonincreasing in each coordinate.
Let $(S, p)$ and $(S', p')$ be two zeros of $w$ with $S < S'$.
Then $p' \le p$.
Indeed, if $p < p'$, monotonicity would make every point of the rectangle $[S, S'] \times [p, p']$ a zero, which is impossible, since this rectangle contains two points with the same $S (1 - p)$ and different $S p$.
Thus if the limit set contains fixed points with two different totals, the shares of every player at the fixed point with the larger total are at most those at the other fixed point.
Since the shares sum to one, each player has the same share at all fixed points in the limit set.
By connectedness, the totals at these fixed points form an interval $[S_-, S_+]$ with $S_- < S_+$.
No share equals one, since otherwise that player would face zero actions of the others at both $S_-$ and $S_+$ and would therefore choose the same action $b_i(0)$ at both totals.
Let $p_i$ be the common shares.
For $S$ in $(S_-, S_+)$, the players with $p_i > 0$, which we call active, satisfy $b_i(s) = p_i s / (1 - p_i)$ on an interval of values of $s$ around $S (1 - p_i)$.
Each of the other players has $x_i = 0$ at every fixed point in the limit set, so $s_i = S$ there, and $b_i(S) = 0$ for all $S \in [S_-, S_+]$.

Fix $S_0 \in (S_-, S_+)$, and consider the ratios $r_i = x_i / p_i$ of the active players and the total action $J_0$ of the other players.
Near the fixed point with total $S_0$, the values $s_i$ of these other players lie in $(S_-, S_+)$, so $J_0$ decreases at least exponentially.
For an active player $i$, while the other players' total action stays in the interval on which $b_i$ is linear, the dynamics give
\[
    \dot r_i = \frac{a_i}{1 - p_i} \Big[\sum_{j \ne i,\ p_j > 0} p_j (r_j - r_i) + J_0\Big],
\]
since the shares of the active players sum to one.
Hence the smallest ratio does not decrease, and the largest ratio increases at a rate of at most $C J_0$ for a constant $C$.
Choose a closed interval around $S_0$ that excludes $S_-$ and $S_+$, and a bound on $J_0$, both so small that at every profile with all ratios in this interval and $J_0$ below this bound, $J_0$ decreases at least exponentially and the ratios satisfy the displayed equation.
The trajectory comes arbitrarily close to the fixed point with total $S_0$, so at some time all ratios are close to $S_0$ and $J_0$ is arbitrarily small.
From then on, the integral of $J_0$ is at most its value at that time divided by $\amin$.
Hence the ratios never leave the chosen interval, and the total stays away from $S_-$ and $S_+$, which contradicts the fact that the trajectory comes close to the fixed points with these totals.
\end{proof}

\subsection{Proof of Theorem~\ref{thm:additive}}\label{app:additive}
\begin{proof}
We first define a function for each player by integrating along straight lines.
If $\sum_i K_i / (1 + K_i) \le 1$, the sum of these functions is nonincreasing along every trajectory.
Condition~\eqref{eq:additive:cap} is weaker, and the sum can then increase.
In this case, we match the upward and downward crossings of each level of the total action to show that every limit point is still an equilibrium.
Next we show that the trajectory converges to a single equilibrium.
Finally, we construct a periodic trajectory if \eqref{eq:additive:cap} fails.

\paragraph{Integrating along straight lines.}
Let $S = \sum_i x_i$ and $\theta_i = K_i / (1 + K_i)$, and write $v_i = a_i [b_i(S - x_i) - x_i]$ for the velocity that the dynamics prescribe for player $i$ at the profile $x$.
We will also consider paths that are not trajectories, along which $\dot x_i$ and $v_i$ can differ.

Fix a player with $\theta_i > 0$ and omit the index $i$.
We extend $b$ to all real numbers by constants outside the interval of feasible values of $s$.
Consider the line of slope $2 \theta$ through the point $(S, x)$ in the plane of the total and the player's action, as described in \cref{sec:inv:additive}.
Let $c = x - 2 \theta S$ be its intercept.
At the total $r$, the player's action on this line is $2 \theta r + c$, and her displacement is
\[
    D(r, c) = b((1 - 2 \theta) r - c) - 2 \theta r - c .
\]
For two totals, let $k \in [-1, K]$ be the secant slope of $b$ between the corresponding arguments.
Between these totals, $D$ decreases in $r$ at the average rate
\[
    1 + (2 \theta - 1) (1 + k) \ge \min\{1, \theta / (1 - \theta)\} > 0 .
\]
Hence for every $c$ there is a unique total $r_*(c)$ with $D(r_*(c), c) = 0$, and it is Lipschitz continuous in $c$.
Let
\[
    E(S, c) = \int_S^{r_*(c)} D(r, c) \dd r .
\]
Then $E \ge 0$, with equality if and only if $D(S, c) = v / a = 0$.

For each player with $\theta_i > 0$, let $F_i(S, x_i) = a_i E_i(S, x_i - 2 \theta_i S)$.
We claim that along every absolutely continuous curve, at almost every time,
\begin{equation}\label{eq:additive:row}
    \dot F_i = -v_i Z - L_i v_i (v_i - 2 \theta_i Z) + L_i v_i (v_i - \dot x_i)
    \qquad \text{for some } L_i \in [0, 1 / \theta_i] ,
\end{equation}
where $Z = \dot S$.
To see this, we again omit the index $i$ and note that $\partial E / \partial S = -D(S, c)$.
Suppose first that $\theta \ne 1 / 2$, and let $k$ be the secant slope of $b$ between the arguments that correspond to $S$ and $r_*(c)$.
Writing $E$ in terms of a primitive of $b$, we obtain
\[
    \frac{\partial E}{\partial c}
    = -\int_S^{r_*(c)} \big[1 + b'((1 - 2 \theta) r - c)\big] \dd r
    = -(1 + k) (r_*(c) - S) = -L D(S, c) ,
\]
where
\[
    L = \frac{1 + k}{1 + (2 \theta - 1) (1 + k)} .
\]
Since $L$ is increasing in $k$ and $-1 \le k \le K$, we have $0 \le L \le 1 / \theta$.
Now \eqref{eq:additive:row} follows since $a D(S, c) = v$ and $\dot c = \dot x - 2 \theta Z$.
If $\theta = 1 / 2$, the argument $-c$ of $b$ does not depend on $r$.
In this case $E = D(S, c)^2 / 2$, and we obtain \eqref{eq:additive:row} with $L = 1 + b'(-c)$.
At almost every time at which $b$ is not differentiable at $-c$, we have $\dot c = 0$, so we can choose any $L \in [0, 2]$.

The middle term of \eqref{eq:additive:row} is nonpositive if $v_i Z \le 0$.
In general,
\begin{equation}\label{eq:additive:square}
    -L_i v_i (v_i - 2 \theta_i Z)
    = \theta_i Z^2 - L_i (v_i - \theta_i Z)^2 - \theta_i (1 - \theta_i L_i) Z^2 .
\end{equation}
Since the last two terms are nonpositive, the middle term is at most $\theta_i Z^2$.
Along a trajectory, the last term of \eqref{eq:additive:row} vanishes and $\sum_i v_i = Z$.
Thus if all $\theta_i$ are positive and $\sum_i \theta_i \le 1$, the sum of the functions $F_i$ is nonincreasing.

\paragraph{If some upper bound is zero.}
Suppose that $\theta_j = 0$ for some player $j$.
Then \eqref{eq:additive:cap} implies that $\sum_i \theta_i \le 1$.
We show that the same argument applies if we define $F_i$ differently for the players with $\theta_i = 0$.
The best response of such a player is nonincreasing.
We extend it to all real numbers with slope $-1$ outside the interval of feasible values of $s$.
Omitting the index $i$, let $B$ be a primitive of $b$, and let
\[
    F = a \Big(\max_w [B(w) - x w] - B(s) + x s\Big), \qquad s = S - x .
\]
Since $b$ is nonincreasing, $B$ is concave, and the maximum is attained where $b(w) = x$.
For bounded $x$, the maximizers are bounded, so $F$ is locally Lipschitz continuous.
Moreover, $F \ge 0$, with equality if and only if $b(s) = x$.
By the envelope theorem, the derivative of the maximum along the trajectory is $-w \dot x$ at almost every time, so
\[
    \dot F = -v Z + a (b(s) - b(w) + s - w) v .
\]
Since $b$ is nonincreasing and has slopes of at least $-1$, the factor in parentheses is zero or has the sign of $s - w$.
The velocity $v = a (b(s) - b(w))$ is zero or has the opposite sign.
Hence $\dot F \le -v Z$.
Together with \eqref{eq:additive:row} and \eqref{eq:additive:square} for the other players, this gives $\sum_i \dot F_i \le -(1 - \sum_i \theta_i) Z^2 \le 0$.

Thus $\sum_i F_i$ is constant along every complete trajectory in the limit set.
On a time interval on which $Z \ne 0$ along such a trajectory, all the inequalities that we used are equalities.
Hence $\sum_i \theta_i = 1$, and by \eqref{eq:additive:square} we have $L_i = 1 / \theta_i$ and $v_i = \theta_i Z$ for every player with $\theta_i > 0$, first at almost every time and then by continuity on the whole interval.
We use this below to show that $Z$ cannot be nonzero.

\paragraph{Matching upward and downward crossings.}
Suppose from now on that every $\theta_i$ is positive.
As explained in \cref{sec:inv:additive}, we compare times at which the total has the same value, once while it is rising and once while it is falling.
We first prove an integral inequality for closed paths.
We then apply it to a segment of the trajectory that we close by its chord.

Consider a closed polygonal path in $\R^n$ such that $S$ is not constant on any edge and no two vertices have the same total.
By \eqref{eq:additive:row}, the middle term of $\dot F_i$ can be positive only if $v_i Z > 0$, i.e., if $v_i > 0$ at an upward crossing of a level or $v_i < 0$ at a downward crossing.
We therefore consider the two signs of $v_i$ separately.
Let $v_i^+ = \max\{v_i, 0\}$ and $v_i^- = \min\{v_i, 0\}$.
Let $F_i^+$ equal $F_i$ where $v_i > 0$ and zero elsewhere, and let $F_i^-$ equal $F_i$ where $v_i < 0$ and zero elsewhere.
Since $F_i = 0$ where $v_i = 0$, both functions are locally Lipschitz continuous.
For a fixed total, $v_i$ is nonincreasing in $x_i$, since $s + b_i(s)$ is nondecreasing.
By \eqref{eq:additive:row} with $Z = 0$, for a fixed total $F_i^+$ is nonincreasing and $F_i^-$ is nondecreasing in $x_i$.

At every level $S$ that is not the total of a vertex, the path has equally many upward and downward crossings.
For an upward crossing $X$ and a downward crossing $Y$ of the same level, let
\begin{align*}
    C_+(X, Y) &= \sum_{i : X_i < Y_i} \big[F_i^+(S, X_i) - F_i^+(S, Y_i)\big] , \\
    C_-(X, Y) &= \sum_{i : X_i < Y_i} \big[F_i^-(S, X_i) - F_i^-(S, Y_i)\big] .
\end{align*}
By the monotonicity of $F_i^+$ and $F_i^-$, the terms in the first sum are nonnegative and the terms in the second sum are nonpositive, and the differences for players with $X_i \ge Y_i$ have the opposite signs.
Thus $C_+$ is the sum of the positive parts of all $n$ differences, and $C_-$ is the sum of the negative parts.

We consider perfect matchings between the upward and the downward crossings of the level $S$.
Let $W(S)$ be the minimum of the sum of $C_+$ over the matched pairs, taken over all perfect matchings, plus the maximum of the sum of $C_-$, taken over all perfect matchings.
Let $W(S) = 0$ if the path does not reach the level $S$.
We claim that $W$ is continuous and piecewise Lipschitz continuous, so $\int W'(S) \dd S = 0$.
On an interval of levels that contains the total of no vertex, the crossings move along fixed edges, and $W$ is Lipschitz continuous.
At the total of a vertex at which the path keeps rising or keeps falling, the crossings change continuously.
At the total of a vertex $P$ at which the path turns, one upward and one downward crossing, both at $P$, appear or disappear.
It costs nothing to match them with each other.
If a matching instead pairs $X$ with $P$ and $P$ with $Y$, we can pair $X$ with $Y$ and $P$ with itself.
By the triangle inequality for positive and negative parts, this does not increase the sum of $C_+$ and does not decrease the sum of $C_-$.
Hence neither the minimum nor the maximum jumps.

\paragraph{An integral inequality for closed paths.}
We now express $W'$ through the derivatives of the functions $F_i$ along the path.
At almost every level, we can keep the two optimal matchings fixed when we differentiate $W$.
Indeed, there are only finitely many matchings on each interval of levels between vertices, and two absolutely continuous functions have the same derivative almost everywhere on the set where they are equal.

For a matched pair $X, Y$, the matching that minimizes the sum of $C_+$ selects the functions $F_i^+$ with $X_i < Y_i$, and the matching that maximizes the sum of $C_-$ selects the functions $F_i^-$ with $X_i < Y_i$.
At an upward crossing, the total increases in time, so integrating the derivative of a selected function over the level gives the integral of $\dot F_i$ over time.
At a downward crossing, the total decreases in time, but the function enters $C_+$ or $C_-$ with a minus sign, so we again obtain the integral of $\dot F_i$ over time.
Thus the integral over the path of the sum of $\dot F_i$ over the selected players is $\int W'(S) \dd S = 0$.
We bound the contributions of the three terms in \eqref{eq:additive:row}.

\emph{First term.}
Consider a matched pair $X, Y$.
Since $v_i$ is nonincreasing in $x_i$ for a fixed total, $v_i^+(X) - v_i^+(Y)$ is nonnegative if $X_i < Y_i$ and nonpositive otherwise.
Hence the sum of these differences over the selected players is at least their sum over all players, and the same holds for $v_i^-$.
The sum over all players and all pairs does not depend on the matching.
Therefore the first term contributes at most $-\int Z \sum_i v_i \dd t$.

\emph{Middle term.}
At an upward crossing $X$, the middle term can be positive only for a player selected by the first matching.
She satisfies $X_i < Y_i$, where $Y$ is matched with $X$.
At a downward crossing $Y$, the middle term can be positive only for a player selected by the second matching, and again $X_i < Y_i$, where $X$ is matched with $Y$.
In both cases, the set $I$ of these players is a proper subset of the players, since $X$ and $Y$ have the same total.
The last two terms of \eqref{eq:additive:square} are affine in $L_i \in [0, 1 / \theta_i]$, so for $i \in I$ the middle term is at most
\[
    \theta_i Z^2 - \min\big\{\theta_i Z^2, (v_i - \theta_i Z)^2 / \theta_i\big\} .
\]
Let
\[
    \Gamma(v, Z) = \min_{I \subsetneq \{1, \ldots, n\}}
    \Big[\Big(1 - \sum_{i \in I} \theta_i\Big) Z^2
    + \sum_{i \in I} \min\big\{\theta_i Z^2, (v_i - \theta_i Z)^2 / \theta_i\big\}\Big] .
\]
Then the middle term contributes at most $\int (Z^2 - \Gamma(v, Z)) \dd t$.
By \eqref{eq:additive:cap}, the continuous function $\Gamma$ is nonnegative.

\emph{Last term.}
At each time, each player is selected at most once with $v_i \ne 0$.
Hence the last term contributes at most $M \int \|v\| \, \|v - \dot x\| \dd t$ with $M = \max_i 1 / \theta_i$.

Adding the three bounds gives
\begin{equation}\label{eq:additive:path}
    \int \Gamma(v, Z) \dd t \le
    \int \Big[Z \Big(Z - \sum_i v_i\Big) + M \|v\| \, \|v - \dot x\|\Big] \dd t .
\end{equation}
This inequality holds on every closed, piecewise continuously differentiable path.
Indeed, we can approximate the path and its derivative, the latter in $L^2$, by polygonal paths that satisfy the two assumptions on their edges and vertices, and both sides converge.
These polygonal paths may leave the action sets, since we extended the best responses.

Now consider the segment of the trajectory up to some time, and close it by traversing the chord between its endpoints in one unit of time.
On the trajectory, $\dot x = v$ and $Z = \sum_i v_i$, so the right side of \eqref{eq:additive:path} vanishes.
On the chord, it is bounded by a constant that does not depend on the length of the segment.
Hence the integral of $\Gamma$ over the whole trajectory is finite, and by uniform continuity $\Gamma = 0$ at every limit point.
If $Z \ne 0$ at a limit point, there is therefore a proper subset $I$ of the players with $\sum_{i \in I} \theta_i = 1$ and $v_i = \theta_i Z$ for all $i \in I$.
Since all $\theta_i$ are positive, \eqref{eq:additive:cap} would fail if we could add another player to $I$ and still omit one.
Hence $I$ contains all players but one, and the velocity of the remaining player is zero.

\paragraph{Every limit point is an equilibrium.}
We now return to the general case, in which some of the $\theta_i$ can be zero.
Consider a complete trajectory in the limit set.
Suppose that $Z \ne 0$ at some time, and take the maximal open time interval around this time on which $Z \ne 0$.
We claim that there is a player $i$ with $\theta_i > 0$ and $v_i = \theta_i Z$ on the whole interval.
If some $\theta_j$ is zero, we have shown this for every player with $\theta_i > 0$.
If all $\theta_i$ are positive, then at each time the equality holds for all players but one, whose velocity is zero.
By continuity, this is the same player throughout the interval.
For the player $i$ of the claim, at almost every time in the interval,
\[
    \dot v_i = a_i [k_i (Z - v_i) - v_i] = a_i [k_i (1 - \theta_i) - \theta_i] Z ,
\]
where $k_i \le K_i$ is the slope of $b_i$.
The term in brackets is nonpositive, so $|v_i|$ and hence $|Z|$ are nonincreasing on the interval.
Going backward in time, $|Z|$ therefore does not decrease.
Hence $Z$ cannot vanish at a left endpoint of the interval, so the interval extends to $-\infty$ and $S$ is unbounded, a contradiction.
Thus $S$ is constant along the complete trajectory.
Each action $x_i$ then satisfies the scalar equation $\dot x_i = a_i [b_i(S - x_i) - x_i]$, whose right side is nonincreasing in $x_i$.
By the same argument backward in time, $x_i$ is constant.
Hence every limit point is an equilibrium.

\paragraph{Convergence to a single equilibrium.}
If all limit points have the same total action, the trajectory converges by \cref{lem:total}.
Suppose instead that they have different totals.
Since the limit set is connected, these totals form an interval.

Consider two equilibria whose totals differ by $\Delta S > 0$, and let $\Delta x_i$ be the difference of player $i$'s actions.
As shown in \cref{sec:inv:additive}, $\Delta x_i \le \theta_i \Delta S$ for every $i$.
Hence $\Delta x_i \ge (1 - \sum_{j \ne i} \theta_j) \Delta S \ge 0$ by \eqref{eq:additive:cap}.
In particular, no action differs by more than $\Delta S$ between the two equilibria.
It follows that no two limit points have the same total, since both would be arbitrarily close to limit points with slightly different totals.
The limit points therefore form a curve on which every action is a nondecreasing and Lipschitz continuous function of the total $S$.
The sum $s_i$ of the other players' actions increases strictly with $S$ on this curve, so $b_i$ is nondecreasing on the interval of the values that $s_i$ takes there.

Suppose first that every action increases strictly with $S$ on the curve.
Take two limit points whose totals lie in the interior of the interval of totals, and consider the box of all profiles between them.
At each profile in this box, $s_i$ lies between its values at the two limit points, and hence so does the best response $b_i(s_i)$.
Thus the box is forward invariant.
Since the trajectory comes arbitrarily close to a limit point between the two, it enters the box and stays in it.
This contradicts the fact that there are limit points with larger and with smaller totals.

Suppose now that the action of some player $j$ is constant on a part of the curve with totals in a nondegenerate interval.
On this part, the other players account for the whole change of the total, so $\Delta x_i = \theta_i \Delta S$ for all $i \ne j$, and $\sum_{i \ne j} \theta_i = 1$.
Let $\hat \theta_j = 0$ and $\hat \theta_i = \theta_i$ for $i \ne j$.
Then $b_i$ is affine with slope $\hat \theta_i / (1 - \hat \theta_i)$ on the corresponding interval of values of $s_i$.
Near a limit point $e$ in the interior of this part of the curve, the dynamics are therefore
\[
    \frac{\dot x_i}{a_i} = \frac{\hat \theta_i (S - S_e) - (x_i - e_i)}{1 - \hat \theta_i} ,
\]
where $S_e$ is the total at $e$.
Since $\sum_i \hat \theta_i = 1$, the quantity $\sum_i (1 - \hat \theta_i) x_i / a_i$ is conserved.
The trajectory comes arbitrarily close to $e$ at arbitrarily late times and leaves a small ball around $e$ afterward, since there are other limit points.
Consider a limit of the points at which it next leaves the ball.
This is a limit point of the trajectory on the same part of the curve, and the conserved quantity has the same value there as at $e$.
However, this quantity increases strictly with the total along the curve, so the limit point is $e$ itself.
This contradicts the fact that it lies on the boundary of the ball.

\paragraph{The condition is necessary.}
Suppose that \eqref{eq:additive:cap} fails, and choose a player $j$ with $\sum_{i \ne j} \theta_i > 1$.
Let $I$ be the set of players $i \ne j$ with $\theta_i > 0$.
Since each $\theta_i$ is less than one, $I$ contains at least two players.
In our example, the players in $I$ have increasing best responses and unit speed, whereas player $j$ has a decreasing best response and a small speed.

Let $t_0 = 1 / \sum_{i \in I} \theta_i < 1$, and for $t$ close to $t_0$ let $p_i = t \theta_i$ and $k_i = p_i / (1 - p_i)$.
The best response of player $i \in I$ is $k_i s_i$, truncated to her action set $[-1, 1]$.
Since $t < 1$, her slope is less than $K_i$.
Player $j$ has the action set $[-n, n]$, speed $\epsilon > 0$, and the best response $-d s_j$ for a fixed $d \in (0, 1)$, which is always feasible.
All other players have the action set $[-1, 1]$, unit speed, and the constant best response zero.
These are the best responses for the utilities $-(x_i - k_i s_i)^2$, $-(x_j + d s_j)^2$, and $-x_i^2$, which are smooth and strictly concave in the player's own action.

We first show that zero is the only equilibrium.
For $i \in I$, solving $x_i = k_i (S - x_i)$ for $x_i$ gives $x_i = p_i S$, so at an equilibrium $x_i$ is $p_i S$ truncated to $[-1, 1]$.
For player $j$, we have $(1 - d) x_j = -d S$.
Hence $S = (1 - d) \sum_{i \in I} x_i$, so
\[
    |S| \le (1 - d) \frac{t}{t_0} |S| .
\]
For $t$ close to $t_0$ this implies $S = 0$, and then all actions are zero.

We now find a periodic trajectory near zero.
The players outside $I \cup \{j\}$ stay at zero.
The other players follow the linear dynamics with the matrix
\[
    \begin{pmatrix} A(t) & k \\ -\epsilon d \one^\top & -\epsilon \end{pmatrix} , \qquad
    A(t) = -\diag(1 + k_i) + k \one^\top .
\]
The matrix $A(t_0)$ has the eigenvalue zero with right eigenvector $u = (p_i)_i$ and a positive left eigenvector $l$ with entries proportional to $1 - p_i$, which we normalize such that $l^\top u = 1$.
It is similar to the sum of a negative definite diagonal matrix and a positive semidefinite matrix of rank one, so this eigenvalue is simple and all other eigenvalues are negative.
The derivative of this eigenvalue with respect to $t$ is $l^\top A'(t_0) u > 0$, since the diagonal entries of $A(t)$ are constant and the other entries increase with $t$.

At $(t, \epsilon) = (t_0, 0)$, the full matrix has a double eigenvalue zero.
Near this point, the sum and the product of the corresponding pair of eigenvalues are smooth functions of $(t, \epsilon)$.
For $\epsilon = 0$, one eigenvalue of the pair is zero, and the other is the eigenvalue of $A(t)$ close to zero, so the derivative of the sum with respect to $t$ is positive.
By the implicit function theorem, we can therefore choose $t = t_0 + O(\epsilon)$ such that the sum is zero.
Expanding the determinant of the full matrix along its last row and dividing by the product of the other eigenvalues, we obtain for the product of the pair
\[
    \epsilon d \, (l^\top k) (\one^\top u) + o(\epsilon) .
\]
This is positive for small $\epsilon$, so the pair is purely imaginary.
The linear dynamics then have periodic trajectories of arbitrarily small amplitude, along which no best response is truncated.
\end{proof}

\subsection{Proof of Theorem~\ref{thm:contest}}\label{app:thm:contest:proof}
\begin{proof}
In the proofs for contests, we write $g_i = f_i^{-1}$ for the inverse of the impact function and $C_i = c_i \circ g_i$ for the cost of impact.

\paragraph{Best responses and trajectories.}
If the other players' total impact $s$ is positive, the share $x / (x + s)$ is strictly concave and increasing in the player's impact $x$.
Since $V_i$ is increasing and concave and $C_i$ is convex, the utility as a function of impact has a unique maximizer.
The corresponding optimal effort is continuous in $s$, and it is at most $c_i^{-1}(V_i(1) - V_i(0))$, since a larger effort is worse than zero effort.
As $s \downarrow 0$, the optimal effort tends to zero, since a fixed small positive effort wins a share close to one at a small cost.
We therefore set the best response at $s = 0$ to zero, although no maximizer exists there.
Since the best responses are continuous and bounded, trajectories exist for all positive times, and by \eqref{eq:average} positive efforts stay positive.

\paragraph{The total impact stays away from zero.}
For each fixed $K > 0$, we have $b_i(s) > K s$ for all sufficiently small $s > 0$.
Indeed, the impact $(K + 1) s$ gives the share $(K + 1) / (K + 2)$, which is larger than the share $K / (K + 1)$ given by any impact at most $K s$, whereas its cost tends to zero.
By concavity of $f_i$, the impact changes at a rate $\dot x_i \ge a_i (b_i - x_i)$ at almost every time while the effort is positive, as explained in \cref{sec:inv:contest}.
A player whose effort is zero on a time interval has a zero best response there, and each player's effort changes from zero to positive at most once.
Hence for small $S > 0$,
\[
    \dot S \ge \sum_i a_i b_i(s_i) - \amax S \ge [K (n - 1) \amin - \amax] S ,
\]
since $\sum_i s_i = (n - 1) S$.
Taking $K$ large shows that $S$ stays bounded away from zero.
Moreover, the limit set contains no profile at which exactly one player exerts positive effort.
Indeed, consider a complete trajectory in the limit set through such a profile, which we obtain from time translates of the trajectory in effort coordinates.
Since positive efforts stay positive, the efforts of the other players are zero throughout the past of this complete trajectory.
The best response of the remaining player is then zero, so her effort grows exponentially backward in time, which contradicts boundedness.
Thus every profile in the limit set has at least two players with positive effort.
Since the limit set is compact, the total impact of each player's opponents is bounded away from zero after some time.

\paragraph{Two players.}
For two players, the best responses in effort coordinates are continuous functions of the opponent's effort, after setting them to zero at zero.
The proof of \cref{thm:plane} uses only the continuity of the best responses, so the trajectory in effort coordinates converges.
Since the opponents' impacts stay bounded away from zero, the limit is a Nash equilibrium.

\paragraph{Uniqueness of the equilibrium.}
Suppose that every $V_i$ is differentiable on $(0, 1)$.
At an equilibrium with total impact $T > 0$, the share $p_i$ of player $i$ is zero if $V_i'(0+) \le T C_i'(0+)$, and otherwise it solves
\begin{equation}\label{eq:ainv:MC}
    V_i'(p)(1 - p) \in T\, \partial C_i(T p) .
\end{equation}
For fixed $T$, the left side decreases strictly in $p$, and the right side is the subdifferential of a convex function, so there is exactly one solution.
If impact is bounded, we use its range open at the upper end, where $C_i$ tends to infinity.
A positive solution is strictly below one.
At any fixed positive share, the right side increases strictly with $T$, so the solution $p_i(T)$ is continuous and strictly decreasing in $T$ while it is positive.
Each $p_i(T)$ tends to one as $T \to 0$ and to zero as $T \to \infty$, so $\sum_i p_i(T)$ equals one for exactly one value of $T$.
This determines the total impact and the shares at every equilibrium, so the equilibrium is unique.

\paragraph{The conditions on the best response.}
For case (ii), we verify the conditions in \eqref{eq:slopes} as in \cref{sec:inv:contest}, now allowing nonsmooth $V_i$ and $C_i$.
Fix a player and suppress her index.
At an optimum $b$ against $s$, the product of $s / (s + b)^2$ and some supergradient of $V$ at the share is a subgradient of $C$ at $b$.
At $b = 0$, any slope at most $C'(0+)$ counts as a subgradient.
For $s_2 > s_1 > 0$, write $b_k = b(s_k)$ and $p_k = b_k / (s_k + b_k)$.
Then $p_2 \le p_1$.
Indeed, suppose that $p_2 > p_1$.
Then $b_2 > b_1$, so the subgradients of $C$ at $b_2$ are at least those at $b_1$.
On the other hand, the supergradients of $V$ at $p_2$ are at most those at $p_1$, and they are positive since $V$ is strictly increasing.
Moreover, since $p_2 > p_1$ and $s_2 + b_2 > s_1 + b_1$, the derivative $(1 - p) / (s + b)$ of the share with respect to impact is strictly smaller at $(s_2, b_2)$ than at $(s_1, b_1)$.
This contradicts the optimality conditions at $b_1$ and $b_2$.
The cases with zero best responses follow from the condition $V'(0+) \le s\, C'(0+)$ for a zero best response.
Suppose now that $b_2 < b_1$.
Then the subgradients of $C$ at $b_2$ are at most those at $b_1$, and since $p_2 < p_1$, the supergradients of $V$ at $p_2$ are at least those at $p_1$.
The optimality conditions therefore give $s_2 / (s_2 + b_2)^2 \le s_1 / (s_1 + b_1)^2$.
As in \cref{sec:inv:contest}, taking square roots and rearranging gives $b_1 - b_2 \le (s_2 - s_1) / 2$.
Hence $b_2 - b_1 \ge -(s_2 - s_1) / 2$ in either case.
Together with the monotonicity of the share, which gives $b_2 \le b_1 s_2 / s_1$, this shows that $b$ is locally Lipschitz continuous and that $-1/2 \le b'(s) \le b(s) / s$ at almost every $s$.

\paragraph{The rate of change of the impact.}
For a power impact function, differentiating $x_i = f_i(y_i)$ along \eqref{eq:effort} gives \eqref{eq:wp}.
If $\gamma > 1$, the cost of impact $C$ has right derivative zero at zero.
A player with $\gamma > 1$ therefore has a positive best response against every positive total of the other players, so by \eqref{eq:average} her effort is eventually bounded away from zero.
As explained in \cref{sec:inv:contest}, $w$ is nonincreasing in $\xi$ at a fixed share by the monotonicity of $b(s) / s$, and nonincreasing in $\zeta$ at a fixed total by the bound $b' \ge -1/2$.
These inequalities hold at almost every point and integrate along segments, since $b$ is locally Lipschitz continuous.
For arguments of $b$ below zero we use the value $b = 0$.
If $\gamma > 1$, then on compact sets of profiles with $p > 0$, the positive part of the integrand in \eqref{eq:energy} vanishes for large $h \ge 0$, and the negative part for $h \le 0$ is at most $p e^h / \gamma$.
If $\gamma = 1$, zero shares are treated as in the proof of \cref{thm:inv}.

The argument in the proof of \cref{thm:inv} now gives \eqref{eq:squares} with $d_i = \dot x_i$, since $a_i w_i = d_i / S$.
On a complete trajectory in the limit set with $Z \ne 0$, all shares are constant and $\dot \xi = \sum_i a_i w_i$ is a nonincreasing function of $\xi$.
If $Z = 0$, each $w_i$ is nonincreasing in the player's own share.
The two arguments backward in time in the proof of \cref{thm:inv} therefore show that every limit point is a fixed point.
At a given total, the share of each player at a fixed point is unique, since $w$ is strictly decreasing in $\zeta$, even if $V_i$ is not differentiable.
Two fixed points with different totals would again lead to a segment of fixed points with the same shares, and the last part of the proof of \cref{thm:inv} applies.
This argument uses two facts.
First, the players with zero shares have linear impact functions, since a player with $\gamma > 1$ has a positive best response.
Second, on the positive coordinates, the ratio $\dot x_i / (b_i - x_i)$ extends to a positive bounded function near a fixed point, by the secant formula for power functions.
Hence the trajectory converges to a single fixed point, which is a Nash equilibrium since the total impact of each player's opponents stays bounded away from zero.
\end{proof}

\subsection{Proof of Theorem~\ref{thm:impact}}\label{app:thm:impact:proof}
\begin{proof}
From \cref{app:thm:contest:proof}, we use the bounds on the efforts and on the other players' total impact and the uniqueness of the equilibrium.
That proof also shows that the optimal share $b_i(s) / (s + b_i(s))$ is nonincreasing in $s$, and $b_i$ is locally Lipschitz continuous with $-1/2 \le b_i'(s) \le b_i(s) / s$ at almost every $s$.
These properties use only the convexity of the cost of impact, so they hold for all the impact functions considered here.
Write $d_i = \dot x_i$ and $Z = \dot S$.
Since $\dot p_i = (d_i - p_i Z) / S$, the bound~\eqref{eq:term:bound} is
\begin{equation}\label{eq:impact:balance}
    a_i \dot E_i \le \frac{p_i Z^2 - d_i Z}{S^2}.
\end{equation}
The right sides sum to zero over the players, since the shares sum to one and the velocities $d_i$ sum to $Z$.
Players with power impact functions satisfy this bound by \eqref{eq:square:one}.
For every other player, we show that the term $E_i$ described in \cref{sec:inv:contest} satisfies the same bound, with strict inequality whenever she decreases her effort.
We first prove the bound on time intervals on which $d_i$ is strictly positive or strictly negative.
We then explain how to integrate it along the trajectory, and finally we add the integrated bounds over the players.

\paragraph{Condition (i) in terms of the inverse impact function.}
Fix a player satisfying (i) and (ii), and suppress her index.
Write $g = f^{-1}$ and define
\[
    A(x) = \frac{x g''(x)}{g'(x)},\qquad \eta(x) = \frac{x g'(x)}{g(x)},\qquad
    \omega(x) = \frac{1}{g'(x)} .
\]
Since $\omega = f' \circ g$ and $f$ is concave, $\omega$ is nonincreasing.
Condition (i) is equivalent to the convexity of $\omega$ together with the inequality $\eta(x) \le 2 + A(x)$.
Indeed, $\omega'(x) = (\log f')'(g(x))$, so $\omega$ is convex if and only if $\log f'$ is convex.
The derivative of $1 / f(e^z)$ at $z = \log g(x)$ is $-1 / (x \eta(x))$, so $1 / f(e^z)$ is convex if and only if $x \eta(x)$ is nondecreasing.
Since $x \eta'(x) / \eta(x) = 1 + A(x) - \eta(x)$, this holds if and only if $\eta(x) \le 2 + A(x)$.

For fixed $x > 0$ and $0 < w \le x$, let $R(w) = g'(w) / g'(x)$, and set $R(0) = g'(0+) / g'(x)$.
We will use the inequalities
\begin{equation}\label{eq:impact:chord}
    (j + A(x)) R(w) \le j + A(w) \quad (j = 1,2), \qquad
    \int_w^x R(v)^2 \dd v \ge (x - w) R(w).
\end{equation}
For the first, we have $(j + A(x)) R(w) = (j \omega(x) - x \omega'(x)) / \omega(w)$ and $j + A(w) = (j \omega(w) - w \omega'(w)) / \omega(w)$.
The function $v \mapsto j \omega(v) - v \omega'(v)$ is nonincreasing for $j = 1, 2$, since $\omega'$ is nonpositive and nondecreasing.
For the second inequality, we bound $\omega(v)$ from above by the chord joining its values at $w$ and $x$.
The integral of the reciprocal square of this chord over $[w, x]$ is $(x - w) / (\omega(w) \omega(x))$, which gives the bound for $w > 0$.
It extends to $w = 0$ by continuity.

\paragraph{The response in efforts.}
Write $b(s)$ for the optimal impact and $B(s) = g(b(s))$ for the optimal effort.
We show that at almost every $s > 0$ with $b = b(s) > 0$,
\begin{equation}\label{eq:impact:target}
    -\frac{1}{2 + A(b)} \le b'(s),\qquad s B'(s) \le g(b).
\end{equation}
With $p = b / (s + b)$, the marginal benefit of effort
\[
    M(s) = \frac{V'(p) s}{(s + b)^2 g'(b)}
\]
is a subgradient of the cost of effort at $B(s)$.
Since the subdifferential of a convex function is monotone and $B$ moves in the same direction as $b$, we have $M'(s) \ge 0$ where $b'(s) > 0$ and $M'(s) \le 0$ where $b'(s) < 0$, also at kinks of the cost.
Let $\rho = -p V''(p) / V'(p)$ and $N = 2 p + (1 - p)\rho$, so that $2p \le N \le 1 + p$ by (ii).
Logarithmic differentiation gives
\[
    \frac{s M'(s)}{M(s)} = N - 1 - (N + A(b)) \frac{s b'(s)}{b}.
\]
If $b' < 0$, then $M'(s) \le 0$ gives $-s b' / b \le (1 - N) / (N + A(b))$, which decreases in $N$.
Hence $N \ge 2p$ gives $-b' \le p(1 - 2p) / ((1 - p)(2p + A(b))) \le 1 / (2 + A(b))$, where the last step uses $(1 - p)(2p + A(b)) - p(1 - 2p)(2 + A(b)) = A(b)[p^2 + (1 - p)^2] + 2p^2 \ge 0$.
If $b' > 0$, then $M'(s) \ge 0$ gives $s b' / b \le (N - 1) / (N + A(b))$, which increases in $N$.
Hence $N \le 1 + p$ gives $s b' / b \le p / (1 + p + A(b)) \le 1 / (2 + A(b)) \le 1 / \eta(b)$, and so $s B'(s) = s g'(b) b'(s) \le g(b)$.

\paragraph{Integrating up to a best response.}
Let $x > 0$ be the current impact, and write $s = S - x$, $p = x/S$, and $q = 1 - p$.
Let
\[
    D = \frac{B(s) - g(x)}{g'(x)},\qquad d = a D = \dot x .
\]
The continuous function $b$ tends to zero at both ends of $(0, \infty)$.
As $s \downarrow 0$, this was shown in \cref{app:thm:contest:proof}.
As $s \to \infty$, it holds because the optimal effort is bounded, so the optimal share tends to zero, and comparison with zero effort then forces the cost of the optimal effort to tend to zero.
For $x \le \max b$, define
\begin{equation}\label{eq:impact:area}
    E(S, x) = \min_{t:\,b(t) = x}
       \left|\int_s^t \frac{|B(u) - g(x)|}{g'(x)(x + u)^2} \dd u\right|.
\end{equation}
The solutions of $b(t) = x$ form a compact subset of $(0, \infty)$, so the minimum exists.
Since the integrand is nonnegative, it suffices to consider the nearest solutions of $b(t) = x$ on the two sides of $s$.
With the share $x / (x + u)$ as the variable of integration, $E$ is the term $E_i$ described in \cref{sec:inv:contest}.

Suppose that $d \ne 0$, and take a minimizing $t$ that is the nearest solution of $b(t) = x$ on its side of $s$.
Let $F$ be the integral in \eqref{eq:impact:area} with this $t$, and differentiate $F$ along the trajectory keeping $t$ fixed.
The derivative of $F$ bounds the upper right Dini derivative of $E$ from above.
Indeed, while the player increases her effort, her impact stays above $b(t)$ and below the current value of $b(s)$, so it equals $b(t')$ for some $t'$ between the current value of $s$ and $t$.
On a decrease, the inequalities reverse.
In either case, the integral up to $t$ bounds the new minimum from above.
Between $s$ and $t$, the difference $B(u) - g(x)$ does not change sign, and it vanishes at $t$.
Since the integrand is locally Lipschitz continuous for positive $u$, we can therefore differentiate under the integral sign, also after a change of variables.

Let $F_{S|x}$ denote the derivative of $F$ with respect to $S$ at fixed $x$, which comes only from the endpoint $s$.
Similarly, let $F_{x|S}$ and $F_{x|q}$ denote the derivatives of $F$ with respect to $x$ holding $S$ and $q$ fixed, respectively.
We will prove the signs in the last column of the following table, with strict inequality also in the second row when $d < 0$.
\[
\begin{array}{c|c|c}
  & F_{S|x} & \text{sign to prove}\\ \hline
  D(t - s) > 0 & -D/S^2 & D F_{x|S} < 0\\
  D(t - s) < 0 &  D/S^2 & D F_{x|q} \le 0
\end{array}
\]
Since $\dot F = F_{S|x} Z + F_{x|S} d$ and $d = a D$, the first row gives $a \dot F = -d Z / S^2 + a^2 D F_{x|S} < -d Z / S^2$.
In the second row, $F_{x|S} = F_{x|q} - D/(x S)$, so $a \dot F = (d Z - d^2 / p) / S^2 + a^2 D F_{x|q} \le (d Z - d^2 / p) / S^2$.
Both bounds imply \eqref{eq:impact:balance}, the first since $p Z^2 \ge 0$ and the second since $(d - pZ)^2 \ge 0$.

\paragraph{An increase in effort.}
Suppose that $b(s) > x$, so that $D > 0$.
We first show that at a fixed total $S$, the function $D$ decreases strictly with $x$.
Writing $h = g''(x) / g'(x) \ge 0$, we have
\[
   -D_{x|S} = 1 + hD + \frac{g'(b)}{g'(x)} b'(s).
\]
Since $h \ge 0$ and $D > 0$, only points with $b'(s) < 0$ need consideration.
Multiplying $-D_{x|S}$ by $g'(x)$ and using $g'(x) D = g(b) - g(x)$, we see that it suffices to show $-b' g'(b) < g'(x) + h [g(b) - g(x)]$.
By \eqref{eq:impact:target} and the inequality $\eta \le 2 + A$,
\[
   -b' g'(b) \le \frac{g(b)}{b}
   \le g'(x) + h [g(b) - g(x)] .
\]
For the last inequality, the tangent to $\omega$ at $x$ gives $(1 - bh)g'(v) \le (1 - (v - x)h)g'(v) \le g'(x)$ for $x \le v \le b$.
Integrating over $[x, b]$ and using $g(x) \le x g'(x)$ gives the inequality, which is strict if $h > 0$.
If $h = 0$, then $g'$ is constant on $[x, b]$, since $\omega$ is convex and nonincreasing, and $b' \ge -1/2$ suffices.

Next, at a fixed $q$, the function $D / x$ is nonincreasing in $x$.
Since $s = x q / (1 - q)$ is proportional to $x$, the derivative of $D / x$ has the sign of $s B'(s) - x g'(x) - (1 + A(x))[g(b) - g(x)]$, which is nonpositive since
\[
  s B'(s) \le g(b) \le x g'(x) + (1 + A(x))[g(b) - g(x)] .
\]
These comparisons hold with $u$ in place of $s$ at every $u$ between $s$ and $t$ at which the derivatives exist.
If $t > s$, we change the variable in \eqref{eq:impact:area} to the total impact $x + u$.
The integrand becomes $D$ at this total divided by the square of the total.
The upper limit $x + t$ moves with $x$, but the integrand vanishes there, so the first comparison gives $F_{x|S} < 0$.
If $t < s$, we instead use the variable $u / (x + u)$.
The integrand, with the limits in increasing order, becomes $D / x$ evaluated at $q = u / (x + u)$.
It vanishes at the lower limit $t / (x + t)$, which moves with $x$, so the second comparison gives $F_{x|q} \le 0$.

\paragraph{A decrease in effort with $t > s$.}
When the player decreases her effort, the comparisons at each point can fail.
We instead write the difference between her current and optimal efforts as
\[
    H(u) = g(x) - B(u) = \int_{b(u)}^x g'(w) \dd w,
\]
and we bound, for each $w$, the range of $u$ over which $b(u) \le w$.
Let $\xi = u / (x + u)$ be the other players' share when their total is $u$, and let $q_* = t / (x + t)$.
We claim that for $s \le u \le t$, writing $b = b(u)$,
\begin{equation}\label{eq:impact:upper}
    \xi \le q_* (b / x) R(b).
\end{equation}
Since the optimal share is nonincreasing in the other players' total, $b / (b + u) \ge x / (x + t)$, and in particular $b > 0$.
If $b < x$, then $B(u) < B(t)$, so the subgradients satisfy $M(u) \le M(t)$.
Since $p V'(p)$ is nondecreasing by (ii), this gives
\[
  R(b) \ge \frac{V'(b/(b + u))}{V'(x/(x + t))}
                \frac{u(x + t)^2}{t(b + u)^2}
       \ge \frac{u x (x + t)}{t b (b + u)}
       \ge \frac{\xi x}{q_* b}.
\]
If $b = x$, the claim reduces to $u \le t$.

Write $A = A(x)$.
In the variable $\xi$, we have $F = (x g'(x))^{-1} \int_q^{q_*} H(u) \dd\xi$, where $u = x \xi / (1 - \xi)$ is proportional to $x$ at fixed $\xi$.
The limit $q_*$ contributes nothing to $F_{x|q}$, since $H(t) = 0$, so
\[
 x^2 g'(x) F_{x|q} = x g'(x)(q_* - q) - (1 + A) \int_q^{q_*} H(u) \dd\xi - \int_q^{q_*} u B'(u) \dd\xi .
\]
Since $u B'(u) \dd\xi = -\xi(1 - \xi) \dd H$, an integration by parts gives
\[
 x^2 g'(x) F_{x|q} =
 x g'(x)(q_* - q) - \int_q^{q_*}(2 + A - 2\xi)H(u)\dd\xi - q(1 - q) H(s).
\]
To bound the two subtracted terms, let $Q(w) = q_* (w/x) R(w)$, which increases from $0$ to $q_* > q$ on $[0, x]$, and choose $w_0$ with $Q(w_0) = q$.
By \eqref{eq:impact:upper}, $w_0 \le b(s)$, so $H(s) \le \int_{w_0}^x g'(w) \dd w$, and $b(u) \le w$ holds only if $\xi \le Q(w)$.
We write $H(u)$ as an integral over $w$ and interchange the order of integration.
Since $2 + A - 2\xi > 0$, integrating $2 + A - 2\xi$ from $q$ to $Q(w)$ then bounds the sum of the two subtracted terms by
\[
    \int_{w_0}^x g'(w)\big[(2 + A)Q(w) - Q(w)^2 - (1 + A)q\big]\dd w .
\]
Dropping the term $-Q(w)^2$ strictly increases this bound.
For $w \ge w_0$, let $\theta = q / Q(w) \le 1$ and $R = R(w)$.
Then \eqref{eq:impact:chord} with $j = 2$ and $R \le 1$ give
\[
   (2 + A)R + \theta[1 - (1 + A)R]
    = (1 - \theta)(2 + A)R + \theta(1 + R) \le 2 + A(w).
\]
Multiplying by $g'(x) Q(w) = q_* w g'(w) / x$ shows that the remaining integrand plus $q g'(x)$ is at most
\[
   q_* (w/x) g'(w)(2 + A(w)) = (q_*/x)(w^2 g'(w))'.
\]
Integrating over $[w_0, x]$ and using $q_* w_0^2 g'(w_0) / x = q w_0 g'(x)$ shows that the sum of the subtracted terms is less than $x g'(x)(q_* - q)$, so $F_{x|q} > 0$.

\paragraph{A decrease in effort with $t < s$.}
Now let $\xi = x / (x + u)$ be the player's share when the other players' total is $u$, and let $p_* = x / (x + t)$.
We first show that $p_* \le 1/2$.
Otherwise $t < x$, and at impact $x$ the factor $u / (x + u)^2$ increases with $u$ just to the right of $t$, whereas $V'(x/(x + u))$ does not decrease.
The marginal benefit at the effort $g(x)$ therefore increases with $u$, so the optimal impact cannot fall below $x$ just to the right of $t$, which contradicts the choice of $t$.
For $t \le u \le s$, we now have $\xi \le p_* R(b(u))$.
Indeed, let $b = b(u)$, and suppose first that $0 < b < x$.
Since $u \ge t$, the optimal share satisfies $b/(b + u) \le p_*$, so $V'(b/(b + u)) \ge V'(p_*)$, and the comparison $M(u) \le M(t)$ gives
\[
 R(b) \ge \frac{u(x + t)^2}{t(b + u)^2}
        \ge \frac{\xi(1 - \xi)}{p_*(1 - p_*)} \ge \frac{\xi}{p_*}.
\]
If $b = 0$, the condition $V'(0+) / u \le c'(0+) g'(0+)$ for a zero best response, together with $c'(0+) \le M(t)$ and $V'(0+) \ge V'(p_*)$, gives $R(0) \ge (x + t)^2 / (u t) \ge \xi / p_*$.
If $b = x$, the bound follows from $\xi \le p_*$.

Now $s = S - x$, and in the variable $\xi$ we have $F = (x g'(x))^{-1} \int_p^{p_*} H(u) \dd\xi$ with $u = x (1 - \xi) / \xi$.
The limit $p = x / S$ moves with $x$ and contributes $-p H(s)$, the limit $p_*$ contributes nothing, and $u B'(u) \dd\xi = \xi(1 - \xi) \dd H$.
Differentiation and an integration by parts therefore give
\begin{equation}\label{eq:impact:left}
 x^2 g'(x) F_{x|S} =
 x g'(x)(p_*-p) - \int_p^{p_*}(A + 2\xi) H(u)\dd\xi - p^2 H(s).
\end{equation}
Let $w_0$ be the smallest $w \in [0, x]$ with $p_* R(w) \ge p$.
Again $w_0 \le b(s)$, so $H(s) \le \int_{w_0}^x g'(w) \dd w$, and $b(u) \le w$ holds only if $\xi \le p_* R(w)$.
Since $A + 2\xi > 0$, interchanging the order of integration and integrating $A + 2\xi$ from $p$ to $p_* R(w)$ bounds the sum of the two subtracted terms by
\[
   \int_{w_0}^x g'(w)\big[(A + p_* R(w))p_* R(w) - A p\big]\dd w .
\]
By \eqref{eq:impact:chord} with $j = 1$, together with $p_* \le 1/2$ and $R \le 1$, we have $(A + p_* R)R \le 1 + A(w) - R / 2$ for $R = R(w)$.
Since $g'(w)(1 + A(w)) = (w g'(w))'$, integrating and using $p_* R(w_0) \ge p$ gives
\begin{align*}
 \frac{x^2 F_{x|S}}{p}
   &\ge -(x - w_0) + A\int_{w_0}^x R(w)\dd w
                     + \frac{p_*}{2p}\int_{w_0}^x R(w)^2\dd w\\
   &\ge -\frac{x - w_0}{2} + A\int_{w_0}^x R(w)\dd w .
\end{align*}
The second inequality uses the chord bound in \eqref{eq:impact:chord} and $p_* R(w_0) \ge p$.
The first inequality is strict if $p_* R(w) < 1/2$ somewhere in $(w_0, x)$.
Otherwise $p_* = 1/2$ and $R = 1$ on this interval, and the second inequality is strict since $p_* > p$.

This estimate gives $F_{x|S} > 0$ when $A \int_{w_0}^x R(w) \dd w \ge x / 2$.
To handle the other cases, keep $x$ and $t$ fixed and regard $F_{x|S}$ as a function of $s$.
This function is locally absolutely continuous and vanishes at $s = t$, and by \eqref{eq:impact:left} its derivative is
\[
     \frac{1 - (A/x)\int_{b(s)}^x R(w)\dd w + R(b(s)) b'(s)}{(x + s)^2}
\]
at almost every $s$.
Since $b' \ge -1/2$, this derivative is positive unless
\begin{equation}\label{eq:impact:test}
    \frac{A}{x} \int_{b(s)}^x R(w)\dd w + \frac{R(b(s))}{2} \ge 1.
\end{equation}
If \eqref{eq:impact:test} holds, then $A\int_{w_0}^x R(w)\dd w \ge x/2$, since $w_0 \le b(s)$ and $R \le 1$, so $F_{x|S} > 0$.
Otherwise, integrating the derivative from $t$, or from the last value of $s$ at which \eqref{eq:impact:test} holds, gives $F_{x|S} > 0$.

\paragraph{Integration along a trajectory.}
We now integrate \eqref{eq:impact:balance} along the trajectory.
Since positive efforts stay positive, after some time the set of players with positive efforts no longer changes, and we consider only such later times.
The total impact of each player's opponents is then bounded above and away from zero.
The impacts of the players with $g'(0+) = 0$ are also bounded away from zero by \eqref{eq:average}, since their optimal efforts are bounded away from zero on this range of totals.
For the other players, $g'$ is bounded below by a positive constant.
Thus the velocity $a_i (B_i(s_i) - g_i(x_i)) / g_i'(x_i)$ of each impact, with $g_i'(0+)$ in place of $g_i'(0)$, is bounded and continuous.
For a player whose effort stays zero, we set $E_i = 0$, and she satisfies \eqref{eq:impact:balance} since $p_i = d_i = 0$.

Once $x \le \max b$, this inequality persists by \eqref{eq:average}, since optimal efforts never exceed $g(\max b)$.
If a player's impact stays above $\max b$ forever, we omit her term from the sum.
Her impact then decreases monotonically, so its total variation $\int |\dot x| \dd t$ is finite.
By starting at a later time if necessary, we can use \eqref{eq:impact:area} for every other player whose impact function is not a power function.

A change of the minimizing endpoint in \eqref{eq:impact:area} causes no difficulty.
On any compact time interval on which $d$ has a strict constant sign, $x$ is bounded away from zero, so the minimizing endpoints stay in a compact subset of $(0, \infty)$.
For each time in the interval, the integral with the minimizing endpoint at that time bounds $E$ from above at all later times in the interval, by the argument for the Dini derivative above.
These integrals with fixed endpoints are uniformly Lipschitz continuous in time.
Consequently, $E$ minus a linear function of time is nonincreasing, so the increment of $E$ is bounded above by the integral of its derivative, which exists almost everywhere.
Whenever $d = 0$, we have $b(s) = x$ and hence $E = 0$.
If $d$ vanishes at the left endpoint of an interval on which $d \ne 0$, we use the value of $s$ at this endpoint as the fixed limit of integration.
By the same argument, the resulting integral bounds $E$ from above, and it tends to zero at the endpoint.
If $d$ vanishes at the right endpoint, then $E = 0$ there, which is at most the limit from the left.
We can therefore integrate \eqref{eq:impact:balance} over the open intervals on which $d \ne 0$ and add the results, since the right side of \eqref{eq:impact:balance} is nonnegative wherever $d = 0$.

Moreover, the inequality in \eqref{eq:impact:balance} holds with a uniform margin at the times at which $d$ is at most a fixed negative constant.
Indeed, $x$ is then bounded away from zero, and $s$ and $t$ stay a positive distance apart.
In any limit of the triples $(x, s, t)$, we have $b(t) = x$ and $b(u) \le x$ for all $u$ between $s$ and $t$.
The formulas for the derivatives in the two cases of a decrease are continuous in these variables, and the strict estimates still apply in the limit.
Additional solutions of $b(u) = x$ between $s$ and $t$ satisfy the bounds on $\xi$ directly, and the inequality $p_* \le 1/2$ in the case $t < s$ passes to the limit.
Here we take limits of the formulas for the derivatives on intervals on which $d < 0$, and we do not differentiate at an additional solution of $b(u) = x$.

\paragraph{The limit set.}
We add the integrated bounds over the players.
The right sides of \eqref{eq:impact:balance} sum to zero over all players.
Hence if the term of a player $j$ is omitted, the right sides for the other players sum to at most a constant times $|d_j|$, since $p_j Z^2 \ge 0$.
The integral of these sums over time is therefore bounded above, and $\sum_i a_i E_i \ge 0$, so the slack in \eqref{eq:impact:balance} has a finite integral over time.
Consider any limit of time translates of the trajectory, which is a complete trajectory in the limit set.
The velocities of the impacts also converge uniformly on compact time intervals, since the vector field is continuous on the closure of the later part of the trajectory, which is compact.
No player whose term is given by \eqref{eq:impact:area} can have a strictly negative velocity on this complete trajectory.
Otherwise, the slack along the original trajectory would be bounded below by a positive constant on infinitely many disjoint time intervals of a fixed positive length.
The omitted players have constant impacts there.

For a player with a power impact function, the slack in \eqref{eq:impact:balance} at a positive share is at least
\[
  S^{-2} \min\{(d_i - p_i Z)^2 / p_i, \, p_i Z^2\}
\]
by \eqref{eq:square:one}.
The same argument therefore gives $d_i = p_i Z$ whenever $Z \ne 0$ on a complete trajectory in the limit set.
This equality also holds at a zero share, since an impact that attains zero on a complete trajectory has zero derivative there.

Suppose that $Z < 0$ on a maximal open interval of such a trajectory.
Since the impacts of the other players are nondecreasing there, adding the equalities $d_i = p_i Z$ over the players with power impact functions shows that their shares sum to one.
These shares are constant on the interval, and $\dot S/S$ is a nonincreasing function of $S$ at fixed shares by \eqref{eq:wp}.
As in \cref{app:thm:inv:proof}, the magnitude of the negative value of $\dot S / S$ does not decrease backward in time.
This contradicts the bounds on $S$ if the interval extends to $-\infty$, and $Z = 0$ at its left endpoint otherwise.
Thus $S$ is nondecreasing on every complete trajectory in the limit set.
On a complete trajectory of constant total, the velocity of each impact has the sign of $b_i(S - x_i) - x_i$.
This difference decreases strictly in $x_i$ since $b_i' \ge -1/2$.
A nonconstant solution cannot be bounded and complete, since its two limiting values would be distinct zeros.
Now the limits of $S$ in both time directions are attained on complete trajectories of constant total, by time translation.
Both totals must equal the equilibrium total by uniqueness.
It follows that every complete trajectory in the limit set is stationary, which proves convergence.

\paragraph{The examples after the theorem.}
We check that the examples after the theorem satisfy condition (i), first for $r = 1$.
We also use the following family of saturating impact functions in \cref{app:thm:lottery:proof},
\begin{equation}\label{eq:saturating}
   f_\beta(y) = 1 - (1 + \beta y)^{-1/\beta}\quad(\beta > 0),\qquad f_0(y) = 1 - e^{-y}.
\end{equation}
The two saturating examples are $f_0$ and $f_1$.
For logarithmic impact and every $f_\beta$, the function $\log f'$ is convex and nonincreasing.
The elasticity $y f'(y) / f(y)$ is nonincreasing, since its reciprocal is $\int_0^1 f'(t y) / f'(y) \dd t$ and each ratio $f'(t y) / f'(y)$ is nondecreasing in $y$ by the formulas for these functions.
The derivative of $1 / f(e^z)$ is minus the elasticity divided by the impact, both evaluated at $y = e^z$, so it is nondecreasing and $1 / f(e^z)$ is convex.
Replacing $f(y)$ by $f(y^r)$ preserves the convexity and monotonicity of $\log f'$ and the monotonicity of the elasticity.
Indeed, the logarithm of the new derivative is $\log f'(y^r) + \log r + (r - 1) \log y$, which is convex and nonincreasing since $y^r$ is concave and increasing.
The new elasticity is $r$ times the old elasticity evaluated at $y^r$.
\end{proof}

\subsection{Proof of Theorem~\ref{thm:units}}\label{app:thm:units:proof}
\begin{proof}
We first prove convergence and the bound on $\mathcal E$.
We bound $-\dot{\mathcal E}$ along trajectories from below by a sum over the players, rewrite this bound using a sum of squares, and then prove an inequality for each player, treating upward and downward moves separately.
We then compare $\mathcal E$ with the Nash gap and with the distance to the equilibrium.
Finally, we prove exponential decay at $\kappa = 1$ and the faster exponent for power values.

\paragraph{Notation.}
Normalize time so that the common speed is one.
Let $W_i(p) = 1 / V_i'(p)$, with the limiting value at zero.
We use the right derivative for $C_i'$ at points where the convex cost $C_i$ is not differentiable.
This convention affects at most countably many points, so it leaves the integral in \eqref{eq:units} unchanged.
To compute the derivative of $\mathcal E$ at a given time, we measure impact in units of the total impact at that time, and we keep this unit fixed while we differentiate.
Thus $\sum_i x_i = 1$ in this calculation, and the functions of impact, such as $C_i$, are rescaled accordingly.
This change of units does not change $\mathcal E$.
Fix a player, suppress her index, and set
\[
 v = 1 - x, \quad b = b_i(v),\quad d = b - x, \quad T = v + b, \quad
 B = \sum_i b_i, \quad Y = B - T = \sum_{j \ne i} d_j .
\]
Here $v$ is the total impact of her opponents, $b$ is her optimal impact, $d$ is her displacement, $T$ is the total impact if she alone moves to $b$, and $Y$ is the sum of her opponents' displacements.
In particular $Y \ge -v$.
For $t$ on the segment between $x$ and $b$, write
\[
 w(t) = W_i(t/(t + v)),\quad \ell = \frac{v}{T^2w(b)},\quad
 P(t) = \frac{w(t)}{w(b)},\quad
 J_t = |\ell - C_i'(t)|,\qquad
 \rho_t = \rho_i(t/(t + v)).
\]
Here $w(t)$ is the reciprocal of the marginal value of the share $t / (t + v)$, and $\ell$ is the marginal value of impact at $b$.
If $b = 0$, then optimality at zero gives $V_i'(0+) \le v\, C_i'(0+) < \infty$, since the right derivative $C_i'(0+)$ is finite.
Thus $w(b) > 0$.
Since $b$ is optimal, $\ell$ is a subgradient of $C_i$ at $b$, also when $b = 0$, where every slope at most $C_i'(0+)$ counts as a subgradient.
By convexity of $C_i$, for $t$ strictly between $x$ and $b$, the difference $\ell - C_i'(t)$ is therefore nonnegative if $d > 0$ and nonpositive if $d < 0$.
We write $\int_{\rm seg}$ for the integral over the segment with the limits in increasing order, $h = |d|$, and $\sigma = \operatorname{sign} d$.
Differentiating $P$ gives the first formula below, which shows that $P$ is nondecreasing, and we set
\[
 P'(t) = \frac{\rho_t vP(t)}{t(t + v)},\quad
 L = \int_{\rm seg}P' = |1 - P(x)|,\quad
 H = \int_{\rm seg}tP'(t)\dd t, \quad
 A = \int_{\rm seg}|1 - P(t)|\dd t.
\]
When the segment reaches zero, we use the continuous extension of $P$ and take the integrals as improper integrals.
The monotone functions in these integrals are smooth inside the segment and continuous up to its endpoints, so the integrals of their derivatives recover their increments.

\paragraph{One player's contribution and its dependence on her opponents.}
Since $\ell w(t) = v P(t) / T^2$ and $\int_x^b P(t) \dd t = d - A$, writing $C_i'(t) = \ell - (\ell - C_i'(t))$ in \eqref{eq:units} gives
\begin{equation}\label{eq:acontest:N3}
 \mathcal E_i = \frac{v}{T^2}(d^2 + A) + \int_{\rm seg} w(t)J_t\dd t.
\end{equation}
The partial derivative of $\mathcal E_i$ with respect to the total impact $v$ of the other players is $x - F_i$ in these units, where
\begin{equation}\label{eq:acontest:N4}
 F_i = \frac b{T^2} - \int_x^b\frac{\rho_t w(t)}{t + v}C_i'(t)\dd t
     = \frac{b - \sigma H}{T^2}
                   +\int_{\rm seg}\frac{\rho_t w(t)}{t + v}J_t\dd t .
\end{equation}
In particular $F_i \ge 0$, since for $d > 0$ we have $H \le bL \le b$.
The upper limit $b$ of the integral in \eqref{eq:units} depends on $v$.
Since $b$ maximizes this integral as a function of its upper limit, the envelope formula shows that the dependence of $b$ on $v$ does not contribute to the derivative.
The derivative of $w(t)$ with respect to $v$ is $-\rho_t w(t)/(t + v)$.
It is bounded on every compact set of profiles at which every player's opponents have positive total impact, uniformly on the corresponding segments.
This justifies differentiation under the integral sign, also for nonsmooth costs.

\paragraph{The derivative of $\mathcal E$ along trajectories.}
Let $z_i$ be the actual rate of change of player $i$'s impact.
Recall from \cref{sec:inv:contest} that $z_i \ge d_i$ by concavity of the impact function.
We differentiate $\mathcal E = \sum_i \mathcal E_i$.
Through the lower limit of the integral in \eqref{eq:units}, player $i$'s own impact contributes $(-v_i + w(x_i) C_i'(x_i)) z_i$.
By \eqref{eq:acontest:N4}, the impacts of her opponents contribute $(x_i - F_i) \sum_{j \ne i} z_j$.
The terms $-v_i z_i$ and $x_i \sum_{j \ne i} z_j$ come from the shares, and they sum to zero over the players, since $\sum_i x_i = 1$.
At almost every time when $x_i$ is a point of nondifferentiability of $C_i$, we have $z_i = 0$, since the velocity vanishes almost everywhere on each level set of $x_i$.
Thus for almost every time the product $C_i'(x_i) z_i$ is the rate of change of the cost $c_i(y_i)$, which is at most $C_i(b) - C_i(x)$ by the convexity of $c_i$ in effort.
Consequently
\begin{equation}\label{eq:acontest:N5}
 -\dot{\mathcal E}
 \ge \sum_i\left[Y F_i - w(x)\big(C_i(b) - C_i(x)\big)\right].
\end{equation}
Indeed, after the cancellation, the terms of $-\dot{\mathcal E}$ other than the cost terms are $\sum_i F_i \sum_{j \ne i} z_j = \sum_i z_i \sum_{j \ne i} F_j$.
Since $\sum_{j \ne i} F_j \ge 0$, replacing each $z_i$ by $d_i \le z_i$ can only decrease this sum, which then equals the sum $\sum_i Y F_i$ in \eqref{eq:acontest:N5}.
This is where we use that the players adjust their efforts and have a common speed.

The calculation is valid at almost every time in each time interval on which the set of players with positive effort does not change.
Since a positive effort stays positive, there are finitely many such intervals.
If a player's effort is zero throughout such an interval, so is her best response.
The chain rule for the cost follows by absolute continuity, or by writing the cost integral in \eqref{eq:units} with effort as the integration variable.
Each $f_i$ is locally Lipschitz at positive efforts.
Since $\mathcal E$ is continuous along the trajectory, the bounds obtained on the separate intervals hold along the whole trajectory.

\paragraph{Decomposition into a sum of squares.}
For $B > 0$,
\begin{equation}\label{eq:acontest:N6}
  \sum_i \frac{bY - vd}{T^2}
    = \sum_i \frac1{T^2}\left[\frac{bY^2}{B} + vd^2\right].
\end{equation}
Indeed, after the substitutions $Y = B - T$, $d = T - 1$, and $T = b + v$, the difference between the terms of player $i$ on the two sides is $x_i - b_i / B$, and these differences sum to zero.
If $B = 0$, the left side equals $\sum_i vd^2/T^2 + 1$, so \eqref{eq:acontest:N6} holds with $\ge$ if we read $bY^2/B$ as zero.

We now rewrite the right side of \eqref{eq:acontest:N5}.
Since $d(\ell - C_i'(t)) \ge 0$ almost everywhere on the segment, we have $C_i(b) - C_i(x) = \ell d - \int_{\rm seg}J_t\dd t$, and hence
\[
 w(x)\big(C_i(b) - C_i(x)\big) = \frac{P(x)vd}{T^2} - w(x)\int_{\rm seg}J_t\dd t .
\]
Since $P$ is nondecreasing and $P(b) = 1$, we also have $-P(x)vd = -vd + vhL$ for either sign of $d$.
With the second expression in \eqref{eq:acontest:N4} and with \eqref{eq:acontest:N6}, the bound \eqref{eq:acontest:N5} becomes
\begin{equation}\label{eq:units:decrease}
 -\dot{\mathcal E} \ge \sum_i\frac1{T^2}\left[\frac{bY^2}{B} + vd^2 + vhL - \sigma YH
 +T^2\int_{\rm seg}\left[w(x) + Y\frac{\rho_t w(t)}{t + v}\right]J_t\dd t\right].
\end{equation}
By \eqref{eq:acontest:N3}, it therefore suffices to prove separately for each player that
\begin{equation}\label{eq:acontest:N7}
 \frac{bY^2}{B} + \tfrac12\kappa vd^2 + vhL - \sigma YH
 + T^2\int_{\rm seg}
       \left[w(x) + Y\frac{\rho_t w(t)}{t + v}\right]J_t\dd t
 \ \ge \ (1 - \kappa)\left[vA+
                T^2\int_{\rm seg}w(t)J_t\dd t\right].
\end{equation}
Indeed, adding $(1 - \kappa/2)vd^2$ to both sides of \eqref{eq:acontest:N7}, dividing by $T^2$, and summing over the players then gives the following inequality, which is stronger than $-\dot{\mathcal E} \ge (1 - \kappa) \mathcal E$,
\begin{equation}\label{eq:acontest:N8}
  -\dot{\mathcal E}\ \ge \ (1 - \kappa)\mathcal E+
                    \tfrac12\kappa\sum_i\frac{v_i d_i^2}{T_i^2}.
\end{equation}
Once \eqref{eq:acontest:N7} is proved, \eqref{eq:acontest:N8} gives in particular $\mathcal E(t) \le e^{-(1 - \kappa) t} \mathcal E(0)$, which is the bound in \cref{thm:units} at unit speed.

\paragraph{Upward moves.}
We prove \eqref{eq:acontest:N7} when $d > 0$.
If $Y < 0$, then by the second expression in \eqref{eq:acontest:N4}, the terms $-YH$ and $T^2 Y \int_{\rm seg} \rho_t w(t) J_t / (t + v) \dd t$ on the left of \eqref{eq:acontest:N7} sum to $T^2 Y (F_i - b / T^2)$.
This is nonnegative, since $Y < 0$ and the first expression in \eqref{eq:acontest:N4} gives $F_i \le b / T^2$, so we may drop these terms.
If $Y \ge 0$, we drop the term with $Y$ in the integral on the left of \eqref{eq:acontest:N7}, which is nonnegative, and we need a lower bound on $bY^2 / B - YH$.
Since $t P'(t) / P(t) = (1 - p) \rho_i(p) \le 1$ at $p = t / (t + v)$, the function $P(t) / t$ is nonincreasing.
Thus $t \le b P(t)$ on this segment, since $P(b) = 1$.
Let $m = 1 - L/2$, so that
\[
 H/b \le \int_x^b PP' = mL, \qquad
 H^2 \le \int_x^b PP' \cdot \int_x^b\frac{t^2P'}P
             \le m L \cdot 4\kappa v d\, b/T .
\]
The first bound uses $t \le b P(t)$ and $P(x) = 1 - L$.
The bound on $H^2$ uses the Cauchy--Schwarz inequality, the identity $t^2 P' / P = \rho_t v t / (t + v)$, and the bounds $\rho_t \le 4\kappa$ and $t / (t + v) \le b / T$.
We minimize over $B = T + Y > 0$, and we then use $H / b \le mL$, $\sqrt{1 - mL} \ge m$, $(1 + m)^2 \ge 4m$, and the bound on $H^2$, to obtain
\[
 \frac{bY^2}{T + Y} - YH
 \ge -bT(1 - \sqrt{1 - H/b})^2
 \ge -\frac{TH^2}{4bm} \ge -\kappa vdL .
\]
Hence in both cases the left side of \eqref{eq:acontest:N7} is at least $(1 - \kappa) v h L + T^2 \int_{\rm seg} w(x) J_t \dd t$.
On this segment, $0 \le J_t \le \ell$, since $0 \le C_i'(t) \le \ell$, and $w(t) \ge w(x)$.
Therefore
\[
 vA + T^2\int_{\rm seg}(w(t) - w(x))J_t\dd t
      \le vA + v\int_x^b(P(t) - P(x))\dd t = vdL .
\]
Multiplying this inequality by $1 - \kappa$ and adding $T^2 \int_{\rm seg} w(x) J_t \dd t$ to both sides shows that $(1 - \kappa) v h L + T^2 \int_{\rm seg} w(x) J_t \dd t$ is at least the right side of \eqref{eq:acontest:N7}.

\paragraph{Downward moves.}
Suppose now that $d < 0$, so that the segment is $[b, x]$ and $w(t) \le w(x)$ on it.
Since $Y \ge -v$, we have $Y \rho_t / (t + v) \ge -(1 - p) \rho_i(p) \ge -\kappa$ at $p = t / (t + v)$.
Hence the coefficient of $J_t$ in the integral on the left of \eqref{eq:acontest:N7} is at least $(1 - \kappa) w(t)$, and it remains to show that $bY^2 / B + \kappa v h^2 / 2 + vhL + YH \ge (1 - \kappa) vA$.
If $Y \ge 0$, this follows from $A \le hL$, which holds since $0 \le P(t) - 1 \le P(x) - 1 = L$ on the segment.
Otherwise, let $\tau = -Y$, so that $0 < \tau \le v$ and $B = T - \tau$.
It remains to show that
\[
    \frac{b\tau^2}{T - \tau} + Q \ge \tau H, \qquad
    Q = v[hL - (1 - \kappa)A + \kappa h^2/2].
\]
If $b = 0$, integration by parts gives $A = hL - H$, so $Q \ge vH \ge \tau H$, which suffices even when $B = 0$.
For $b > 0$, let $q = b / T$.
We show below that
\begin{equation}\label{eq:acontest:N9}
                   H \le Q/T + 2\sqrt{q Q}.
\end{equation}
This suffices, since $Q = \tau Q / T + (B / T) Q$ and, by the inequality of arithmetic and geometric means, $2 \tau \sqrt{q Q} \le (B / T) Q + b \tau^2 / B$.

To prove \eqref{eq:acontest:N9}, we keep $v$ and $b$ fixed, and we regard $H$, $A$, $L$, and $Q$ as functions of the upper end $t = b + h$ of the segment, which increases from $b$ to $x$.
Let $S = t + v$, $p = t / S$, and $R = S / T$.
In $Q$ we replace $h^2 / 2$ by $h^2 / (2S)$, which does not change $Q$ at the endpoint $t = x$, where $S = 1$.
If $\kappa = 0$, then $\rho_t = 0$, so $H = 0$ and \eqref{eq:acontest:N9} is immediate.
Otherwise, for $h > 0$, with primes denoting derivatives with respect to $t$,
\[
 Q \ge \kappa vhL, \qquad
 Q' = v\left[hP' + \kappa L+
                 \frac{\kappa}{2}(1 - R^{-2})\right].
\]
Since $A \ge 0$, we have $Q \le vh(L + \kappa h / (2S))$, hence $Q' \ge vhP' + \kappa Q / h$, and by the inequality of arithmetic and geometric means, $Q' / \sqrt Q \ge 2 \sqrt{v \kappa P'}$.
Both sides of \eqref{eq:acontest:N9} vanish at $h = 0$, so we compare their derivatives.
The derivative of $H$ is $t P'(t) = \rho_t v P(t) / S$.
Using the bounds on $Q'$ and the identity $t - vh/T = qS$, and multiplying by $S / v$, we find that it suffices to check
\[
   \rho_t D - 2\sqrt{\kappa\rho_t D}
        \le \kappa R[L + (1 - R^{-2})/2],\qquad D = qP(t)/p .
\]
The left side is a convex function of $\rho_t \in [0, 4\kappa]$, so it suffices to check the endpoints.
At $\rho_t = 0$ the left side vanishes.
At $\rho_t = 4\kappa$ it equals $4\kappa \sqrt D (\sqrt D - 1)$, which is nonpositive if $D \le 1$.
Otherwise $1 < D \le R$, since $P(t) / t$ is nonincreasing and hence $P(t) \le t / b$.
Also $L = P(t) - 1 \ge D - 1$, since $D \le P(t)$.
Dividing by $\kappa (D - 1)$ and using $D \le R$, we see that the needed inequality at $\rho_t = 4\kappa$ follows from
\[
 \frac{4\sqrt D}{1 + \sqrt D} \le 2 + (R - 1)/2
               \le R + \tfrac12(1 + 1/R).
\]
Integrating the comparison of derivatives from $h = 0$ proves \eqref{eq:acontest:N9}.
Together with the immediate case $d = 0$, this proves \eqref{eq:acontest:N7}.

\paragraph{Convergence.}
As in the proof of \cref{thm:contest}, the total impact of each player's opponents is bounded away from zero after some time.
Since $\mathcal E$ is nonincreasing, it is constant along every complete trajectory in the limit set, so the right side of \eqref{eq:acontest:N8} vanishes there.
If $\kappa < 1$, this forces $\mathcal E = 0$, and if $\kappa = 1$, it forces every $d_i$ to vanish.
In either case every point of the limit set is a Nash equilibrium.
By the argument after \eqref{eq:ainv:MC}, the Nash equilibrium is unique, so the trajectory converges to it.

\paragraph{From units of share to utilities and efforts.}
We continue to use unit speed.
For all sufficiently large times, the total impact and the total impact of each player's opponents are bounded above and bounded away from zero.
For a player whose equilibrium effort is positive, the current and optimal shares approach the same point in $(0,1)$.
For a player whose equilibrium effort is zero, optimality at zero gives $V_i'(0+) \le S^* C_i'(0+) < \infty$, where $S^*$ is the equilibrium total impact.
Thus $V_i'$ is bounded above and away from zero on every segment of shares between a current and an optimal share, uniformly for large times.
Multiplying the integrand in \eqref{eq:units} by $V_i'$ at the corresponding share gives the integrand for the actual gain from deviating.
Since the integrand has constant sign on this segment, the Nash gap is bounded above and below by constant multiples of $\mathcal E$ for all sufficiently large times.

By \eqref{eq:acontest:N3}, $\|d\|^2 \le C \mathcal E$ for a constant $C$, where $d$ is the vector of impact displacements in units of the current total impact.
The inverse impact functions are convex and locally Lipschitz on the relevant intervals, including at zero.
Thus $\|\dot y\| \le C \sqrt{\mathcal E}$.
As in \cref{lem:rates:distance}, an exponent for $\mathcal E$ gives half that exponent for the distance to the equilibrium.
The impacts themselves have the same bound as the efforts.
Indeed, each $f_i$ is locally Lipschitz at positive efforts.
At a zero equilibrium effort, $C_i'(0+) \ge V_i'(0+)/S^* > 0$ and $c_i'(0+)$ is finite, so $f_i'(0+)$ is finite as well.

\paragraph{Exponential decay at $\kappa = 1$.}
For $\kappa < 1$, \eqref{eq:acontest:N8} already gives the exponent $1 - \kappa$.
At $\kappa = 1$ it gives $-\dot{\mathcal E} \ge c \|d\|^2$ for a constant $c > 0$ and all sufficiently large times.
To control the other terms in \eqref{eq:acontest:N3}, we use \eqref{eq:units:decrease}.
On each segment, $w(x)/w(t)$ tends uniformly to one and $Y = O(\|d\|)$, so the coefficient of $J_t$ inside the integral is at least $w(t)/2$ for all sufficiently large times.
Also $h L \ge A$, and $H = O(h)$ since $t P'(t) = \rho_t v P(t)/(t + v)$ is bounded.
Thus the terms $-\sigma Y H/T^2$ sum to at least $-C \|d\|^2$, and comparison with \eqref{eq:acontest:N3} gives
\[
   -\dot{\mathcal E} \ge \mathcal E/2 - C \|d\|^2 .
\]
A convex combination of the two lower bounds on $-\dot{\mathcal E}$, with a small weight on this one, gives $-\dot{\mathcal E} \ge c' \mathcal E$ for some $c' > 0$ and all sufficiently large times, and hence exponential decay.

\paragraph{Power values.}
Suppose now that $V_i(p) = v_i p^{\nu_i}$ with $0 < \nu_i \le 1$ for every $i$, as in the discussion after \cref{thm:units}.
We then recover the exponent one for $\mathcal E$, with a constant that depends on the game and the trajectory.
To bound $-\dot{\mathcal E} - \mathcal E$ from below, we subtract $\mathcal E_i$, written as in \eqref{eq:acontest:N3}, from the term of each player in \eqref{eq:units:decrease}.
For $\nu_i = 1$, $P$ is constant and $\rho_t = 0$, so this player's remaining terms are nonnegative.
Otherwise $V_i'(0+) = \infty$, so the player's equilibrium effort is positive.
Thus $b$ stays bounded away from zero, and $P$ is smooth with uniformly bounded first two derivatives on the segment.
Write $\rho = 1 - \nu_i$ for the constant value of $\rho_i$.
A Taylor expansion at $b$, where $P'(b) = \rho v/(bT)$, gives
\[
    hL - A = \frac{\rho v}{2 b T} d^2 + O(h^3),
    \qquad \sigma H = \frac{\rho v}{T} d + O(h^2).
\]
The difference of the integrals involving $J_t$ is at least $-C \|d\| \mathcal E_i$, since $w(x)/w(t) = 1 + O(h)$ and $Y = O(\|d\|)$.
The remaining terms, before division by $T^2$, satisfy
\begin{align*}
   \frac{bY^2}{B} + v(hL - A) - \sigma YH
   &= \frac bB \left(Y - \frac{B\rho v}{2bT}d\right)^2
      + \frac{\rho v^2(2T - B\rho)}{4 b T^2}d^2 + O(\|d\|^3).
\end{align*}
Since $B, T \to 1$ and $\rho < 1$, both quadratic terms are nonnegative for large times.
Since $\|d\| = O(\sqrt{\mathcal E})$, we obtain $\dot{\mathcal E} \le -\mathcal E + C\mathcal E^{3/2}$.
The already proved exponential bound makes $\sqrt{\mathcal E}$ integrable, so integrating this differential inequality gives $\mathcal E(t) = O(e^{-t})$.
Restoring speed $a$ proves the claimed exponents $a$ for the Nash gap and $a/2$ for the distance to the equilibrium.
\end{proof}

\subsection{Proof of Corollary~\ref{cor:risk}}\label{app:cor:risk:proof}
\begin{proof}
We first show that the expected utility is strictly concave in effort whenever the other players have positive total impact.
We then verify both conditions in \eqref{eq:slopes} for the impact of the best response and prove uniqueness of the Nash equilibrium.
The proof of case (ii) of \cref{thm:contest} then applies.

\paragraph{Notation.}
Fix a player and suppress her index.
Her impact function is $f(y) = k y^r$ with $k > 0$ and $0 < r \le 1$, and as in the proof of \cref{thm:contest}, we let $g = f^{-1}$ and $C = c \circ g$.
Let $x$ be her impact and $s > 0$ the total impact of the other players, and write $T = x + s$, $p = x / T$, and $q = 1 - p$.
Let $z = \omega - C(x)$ be her wealth after paying the cost, and write $\mathcal U$ for her expected utility.
All wealth levels that occur below lie in the interval in \cref{cor:risk}.
Let $L = U(z)$ be her utility after losing and $H = \mathbb E\, U(z + R)$ her expected utility after winning, and let $\Delta = H - L$, so that $\mathcal U = L + p \Delta$.
We write $L'$, $H'$, $L''$, and $H''$ for the derivatives with respect to the wealth $z$, and we define
\[
 A = L'/\Delta, \quad B = H'/\Delta, \quad D = A - B, \quad
 \alpha = -L''/L',\quad \beta = -H''/H'.
\]
Since $U$ is strictly increasing and $R$ is positive with positive probability, $\Delta > 0$.
Since $U' > 0$ and $U'' \le 0$, we have $0 < B \le A$ and $\beta \ge 0$.
Moreover,
\[
 D = \frac{\mathbb E \int_z^{z + R} (-U''(u)) \dd u}{\mathbb E \int_z^{z + R} U'(u) \dd u}
\]
is an average of the absolute risk aversion $-U''/U'$ over the wealth levels between $z$ and $z + R$, with weights $U'$.
Since the absolute risk aversion is nonnegative and nonincreasing, $0 \le D \le \alpha$.

\paragraph{Strict concavity.}
Differentiating $\mathcal U = L + p \Delta$ twice with respect to the impact $x$, with $s$ fixed, gives
\begin{equation}\label{eq:acontest:K4}
 \begin{aligned}
 -\mathcal U_{xx}/\Delta
 &= C''(qA + pB) + (C')^2(qA\alpha + pB\beta)
                  -2q C'D/T + 2q/T^2\\
 &\ge q[(C'D - 1/T)^2 + 1/T^2] > 0 .
 \end{aligned}
\end{equation}
The inequality uses $C'' \ge 0$, $\beta \ge 0$, and $A\alpha \ge D^2$, which follows from $A \ge D$ and $\alpha \ge D$.
This estimate holds at every positive impact, without imposing the first-order condition.
Hence $\mathcal U$ is strictly concave in the impact, and by continuity this extends to the endpoints of the interval of feasible impacts.

Strict concavity in the impact does not directly give strict concavity in effort, since composition with the concave function $f$ is guaranteed to preserve concavity only where $\mathcal U$ is nondecreasing in the impact, and $\mathcal U_x < 0$ is possible.
Instead, we write the expected utility as a function of the effort $y$, with the impact $f(y)$ in the winning probability and the cost $c(y)$ in the wealth, and we differentiate twice with respect to $y$.
Then $-d^2 \mathcal U(f(y),s)/dy^2$ divided by $\Delta$ is given by the first line of \eqref{eq:acontest:K4}, with $C'$ and $C''$ replaced by $c'$ and $c''$, and each $1/T$ replaced by $f'/T$, plus the additional term $-q f''/T \ge 0$.
The same completion of the square shows that the expected utility is strictly concave in effort.

\paragraph{The conditions on the best response.}
The first derivative factors as
\[
 \mathcal U_x = (q\Delta/T)(1 - G),\qquad
 G(T, p) = T C'(Tp)[A + (p/q)B],
\]
where $A$ and $B$ are evaluated at the wealth $\omega - C(Tp)$.
Thus an interior optimal impact satisfies $G = 1$.
The sign of $G - 1$ also determines whether an endpoint of the interval of feasible impacts is optimal.
Write $t = p / q$ and $J = A + tB$, so that $G = T C' J$.
Differentiating with respect to the impact $x = Tp$ gives $A_x = C'A(\alpha - D)$ and $B_x = C'B(\beta - D)$.
Where $G = 1$, we have $TC'D = D/J < 1$, since $J = D + (1 + t) B > D$.
Consequently, at every point where $G = 1$,
\begin{equation}\label{eq:acontest:K5}
 \begin{aligned}
 T G_T &= 1 + pM > 0, \qquad G_p = TC'B/q^2 + M > 0, \\
 M &= T^2[C''J + (C')^2(A(\alpha - D) + tB(\beta - D))].
 \end{aligned}
\end{equation}
The first inequality follows from $M \ge -T^2(C')^2 JD = -TC'D$ and $TC'D < 1$, where the bound on $M$ uses $C'' \ge 0$, $\alpha, \beta \ge 0$, and $TC'J = 1$.
For the second, $C'' \ge 0$, $\alpha \ge D$, and $\beta \ge 0$ give $M \ge -T^2(C')^2tBD$, so $G_p \ge TC'B(1 - pqTC'D)/q^2$, which is positive since $pq \le 1/4$ and $TC'D < 1$.
Differentiating the equation $G(s + b(s), b(s) / (s + b(s))) = 1$ with respect to $s$ on an interval on which the best response $b$ is interior yields
\begin{equation}\label{eq:acontest:K6}
 1 + b' = \frac{G_p}{T G_T + qG_p},\qquad
 b - sb' = \frac{T^2 G_T}{T G_T + qG_p}.
\end{equation}
Thus $1 + b' > 0$ and $b - sb' > 0$ there, which are the two conditions in \eqref{eq:slopes} in differential form.
Both quantities are bounded away from zero on every compact interval of positive $s$ on which the best response is interior.
If $r < 1$, then $g'(0+) = 0$, so $C'(0+) = 0$, and the best response is positive against every positive $s$.
If $r = 1$, the best response can be zero.
At a point where it becomes zero, \eqref{eq:acontest:K5} and \eqref{eq:acontest:K6} extend continuously from the side on which it is positive, since $G = 1$ at $p = 0$ requires $C'(0) > 0$.
By \eqref{eq:acontest:K4}, $-\mathcal U_{xx}$ is bounded below by a positive constant for all positive impacts when $s$ lies in a compact subset of $(0, \infty)$, and the mixed partial derivative $\mathcal U_{xs}$ is bounded there.
By continuity, the expected utility is therefore strongly concave in the impact on the whole interval of feasible impacts, and the best response is locally Lipschitz continuous in $s$.
At almost every $s$ at which the best response is zero or equals the largest feasible impact $f(\bar y)$, we have $b' = 0$.
Thus $1 + b' > 0$ at almost every $s > 0$, and $b - sb' > 0$ at almost every $s$ with $b(s) > 0$, so the best response satisfies both conditions in \eqref{eq:slopes}.

\paragraph{Opponents with a small total impact.}
As $s \downarrow 0$, we have $b(s) \to 0$ and $b(s) / s \to \infty$.
Indeed, for small $s$, every impact that is bounded away from zero gives a lower expected utility than a fixed smaller positive impact, since both win with probability close to one and the smaller impact costs less.
Moreover, for each fixed $K > 0$, the impact $(K + 1) s$ gives a strictly larger limiting winning probability than every impact at most $K s$, at a cost that vanishes as $s \to 0$.
These comparisons also hold for random prizes, since $\Delta > 0$.
As in the proof of \cref{thm:contest}, we set $b(0) = 0$.
The argument there then shows that the total impact stays bounded away from zero, and that the limit set contains no profile at which at most one player exerts positive effort.
Since at least two players initially exert positive effort and positive efforts stay positive, the best response to opponents with zero total impact is never needed along a trajectory.
No profile at which exactly one player exerts positive effort is a Nash equilibrium, since that player can lower her effort and still win with probability one.
At zero total effort, any player can gain by exerting a small positive effort.

\paragraph{Uniqueness of the equilibrium.}
For $T > 0$, let $p(T)$ be the share $p$ such that the impact $Tp$ is a best response if the opponents have the total impact $T (1 - p)$.
Thus $p(T)$ solves $G(T, p) = 1$ subject to $0 \le p \le f(\bar y)/T$ and $p < 1$, where at an endpoint the equation is replaced by the inequality on $G - 1$ that makes the endpoint optimal.
There is exactly one such share, since by \eqref{eq:acontest:K5}, $G(T, \cdot)$ crosses one only upward, and $G \to \infty$ as $p \uparrow 1$ if this endpoint is feasible.
By \eqref{eq:acontest:K5}, $G(\cdot, p)$ also crosses one only upward for each fixed positive $p$.
Together with the bound $f(\bar y) / T$, which decreases in $T$, this shows that $p(T)$ is continuous and strictly decreasing in $T$ while it is positive.
For each player, $p_i(T)$ tends to one as $T \to 0$ and to zero as $T \to \infty$.
Hence $\sum_i p_i(T)$ equals one for exactly one value of $T$, and the Nash equilibrium is unique.

\paragraph{Convergence.}
The rate of change of the impact is again given by \eqref{eq:wp}.
In \cref{sec:inv:contest}, the function \eqref{eq:wp} is nonincreasing in $\zeta$ at a fixed total because $b' \ge -1/2$.
The same inequality of arithmetic and geometric means shows that $b' > -1$ suffices.
With $b(0) = 0$, the Lyapunov function \eqref{eq:energy} and the argument for the limit set in the proof of \cref{thm:contest} apply.
Hence every trajectory converges to a Nash equilibrium, which is the unique one.
\end{proof}

\subsection{Proof of Corollary~\ref{cor:auction}}\label{app:cor:auction:proof}
\begin{proof}
Fix a bidder and let $s > 0$ be the sum of the other bids.
For a share $p \in [0,1)$ the required bid is $s p / (1 - p)$, so the bidder maximizes
\[
    V(p) - s^2 p / (1 - p).
\]
The optimum is unique and continuous in $s$, and the optimal share is nonincreasing in $s$ by comparison of the objectives at two optima.
Write $b(s)$ for the optimal bid and $T = s + b(s)$.
Since the derivative of $s^2p/(1 - p)$ with respect to $p$ is $s^2/(1 - p)^2 = T^2$ at the optimum, $T^2$ is a supergradient of $V$ there if $p > 0$.
If the optimal share is zero, then $s^2 \ge V'(0+)$, so $T^2 = s^2$ is again a supergradient of $V$ at zero.
Since $V$ is concave, if the optimal share decreases strictly as $s$ increases, then $T$ does not decrease.
If the optimal share does not change, then $T = s / (1 - p)$ increases with $s$.
Thus $T = s + b(s)$ is nondecreasing and the optimal share is nonincreasing in $s$, which are the two conditions of \eqref{eq:slopes}.

As $s \downarrow 0$, the optimal share tends to one, since any fixed share below one becomes arbitrarily cheap.
Hence $b(s) / s \to \infty$, and $b(s) \to \sqrt{V'(1-)}$ since $T^2$ is a supergradient of $V$ at the optimal share.
We extend $b$ continuously to $s = 0$ by this limit.
This extension is bounded near zero, and $s b(s) \le V(1) - V(0)$ bounds the optimal bid for larger $s$.
Thus trajectories exist, stay bounded, and keep at least two bids positive at every finite time.
Since $b(s)/s \to \infty$ as $s \downarrow 0$, the argument in \cref{app:thm:contest:proof} keeps the total bid bounded away from zero.
By \cref{thm:inv}, the bids converge to a fixed point of the extended best responses.

Since the total bid stays bounded away from zero, some limiting bid is positive.
If at least two limiting bids are positive, every bidder faces a positive total of the other bids, so the fixed point is a Nash equilibrium.
If only one limiting bid is positive, that bidder gets the whole good for free, so her limiting bid is optimal, and the zero bids of the other bidders are best responses to her bid.
Thus the limiting bids form a Nash equilibrium in every case.
The square of the limiting total bid is a supergradient of each $V_i$ at the limiting share, also at a share of one by the extension of $b$ to $s = 0$.
Adding the supergradient inequalities over the bidders proves efficiency.
\end{proof}

\section{Future Actions and Congestion Games}\label{app:future}

\subsection{Proof of Proposition~\ref{prop:loads}}\label{app:prop:loads:proof}
\begin{proof}
We first show that the marginal costs are strictly monotone, so the equilibrium is unique.
We then show that the Nash gap decreases, first when the speeds are equal and then when they differ.
Let $\gamma_n = 2 + 4 / (n - 1)$ and $F_i = \nabla_{x_i} C_i$.

\paragraph{Strict monotonicity.}
Consider a resource with $S > 0$, suppress its index, and let $p_i = x_i / S$ and $g = S \ell''(S) / \ell'(S)$.
In a direction $z$ with $Z = \sum_i z_i$, the contribution of this resource to $z^\top DF(x) z$, divided by $\ell'(S)$, is
\begin{equation}\label{eq:aload:C1}
    \sum_i z_i^2 + Z^2 + g Z \sum_i p_i z_i .
\end{equation}
Harks~\cite[equations (2)--(3)]{harks2026monotonicity} derives the same form.
We determine the directions in which it can vanish if $g \le \gamma_n$.
Since \eqref{eq:aload:C1} is affine in the shares $p_i$, which sum to one, it is a convex combination of its values when one user $j$ carries the whole load, i.e., when $p_j = 1$.
Suppose that $p_j = 1$.
If $Z z_j \ge 0$, then \eqref{eq:aload:C1} is positive for $z \ne 0$.
Otherwise, let $v = |z_j|$ and $y = |Z|$.
The other $n - 1$ components sum to $Z - z_j$, which has absolute value $y + v$, so by the Cauchy--Schwarz inequality \eqref{eq:aload:C1} is at least
\[
    v^2 + \frac{(y + v)^2}{n - 1} + y^2 - g y v
    = \frac{n (y - v)^2}{n - 1} + (\gamma_n - g) y v .
\]
Hence if $p_j = 1$, the form \eqref{eq:aload:C1} is nonnegative.
It vanishes for some $z \ne 0$ only if $g = \gamma_n$, $z_j = -Z$, and all other components of $z$ equal $2 Z / (n - 1)$.
We call such a direction a \emph{null direction}.
The null directions for different users $j$ lie on different lines.
Therefore \eqref{eq:aload:C1} is positive for all $z \ne 0$ unless $g = \gamma_n$ and one user carries the whole load.

Now consider the segment between two different profiles.
On a resource with $\ell'(0) > 0$, the calculation above also applies at $S = 0$, with $g = 0$ and with one-sided derivatives.
On a resource with $\ell'(0) = 0$, we have $S = 0$ only at an endpoint of the segment, unless the direction of the segment is zero on this resource.
At interior points of the segment, this direction is not a null direction on any resource.
Indeed, if a user has zero load on a resource at an interior point, then her load on this resource is zero on the whole segment, since it is nonnegative.
A null direction, in contrast, has the nonzero components $2 Z / (n - 1)$ for all users except the one who carries the whole load.
Integrating the derivative along the segment therefore shows that $F$ is strictly monotone if $E \le \gamma_n$.
By the variational inequalities, there is at most one equilibrium.

Since the delays are increasing and convex, each cost is strictly convex in the user's own loads.
Hence the best responses are unique and continuous, and an equilibrium exists by Brouwer's fixed point theorem.

\paragraph{The derivative of the Nash gap.}
Suppose first that the speeds are equal, and rescale time such that they are one.
On a given resource, let $b_i = x_i + d_i$ be user $i$'s load at her best response, and let $Z = \sum_i d_i$, so that $Z = \dot S$.
Let $G = \sum_i g_i$ be the Nash gap, and let $N_i \ge 0$ be the inner product of $-F_i(b_i, x_{-i})$ with the whole vector $b_i - x_i$ of displacements of user $i$, which is nonnegative by the optimality of $b_i$.
Then
\begin{equation}\label{eq:aload:C2}
\begin{split}
    -\dot G &= \sum_i N_i + \sum_e B_e , \\
    B_e &= \sum_i d_i [\ell(S + d_i) - \ell(S)] + Z^2 \ell'(S)
    + Z \sum_i b_i [\ell'(S + d_i) - \ell'(S)] .
\end{split}
\end{equation}
Indeed, the derivatives of user $i$'s cost on the resource with respect to her own load and to another user's load are $\ell(S) + x_i \ell'(S) + t_i$ and $x_i \ell'(S)$, respectively, where $t_i$ is her toll.
At her best response, her load is $b_i$ and the total load is $S + d_i$.
We obtain \eqref{eq:aload:C2} from the envelope theorem after subtracting $N_i$ and using $\sum_i b_i = S + Z$.

We show that $B_e > 0$ whenever some $d_i$ is nonzero on the resource.
If $S = 0$, all $d_i$ are nonnegative and this is immediate, so let $S > 0$.
We divide all loads and displacements by $S$ and divide $B_e$ by $S^2 \ell'(S)$.
Let $k = \max\{n, 5\} - 1$ and $\gamma = 2 + 4 / k$.
Then $\gamma$ equals the bound $\min\{3, \gamma_n\}$ on $E$ in \cref{prop:loads}.
We add users with zero loads if necessary, so that there are $k + 1$ users.
Let $\varphi(s) = \ell'(S s) / \ell'(S)$, so $\varphi(1) = 1$.
For every positive $s$ between $1$ and $1 + d_i$, the load $S s$ results from a unilateral deviation of user $i$, so $0 \le s \varphi'(s) \le E \varphi(s) \le \gamma \varphi(s)$.
In the rescaled variables, $B_e / (S^2 \ell'(S))$ equals
\begin{equation}\label{eq:aload:C3}
    \sum_i d_i \int_1^{1 + d_i} \varphi(s) \dd s + Z^2 + Z \sum_i b_i [\varphi(1 + d_i) - 1] .
\end{equation}
Only the last sum can be negative, through users who move against the total, i.e., users for whom $d_i$ and $Z$ have opposite signs.
If $Z = 0$ or there are no such users, \eqref{eq:aload:C3} is positive.
We consider the two possible signs of $Z$ separately.

\paragraph{Increasing total load.}
Suppose that $y = Z > 0$ and $v = \max_i (-d_i) > 0$, and let $L$ be the average of $\varphi$ on $[1 - v, 1]$.
The user with $d_i = -v$ contributes $v^2 L$ to the first sum in \eqref{eq:aload:C3}.
The positive displacements belong to at most $k$ users and sum to at least $y + v$, and $\varphi \ge 1$ on $[1, \infty)$, so they contribute at least $(y + v)^2 / k$.
The users with negative displacements have a total load of at most $1 - v$ at their best responses.
Hence \eqref{eq:aload:C3} is at least
\[
    v^2 L + \frac{(y + v)^2}{k} + y^2 - y (1 - v) (1 - \varphi(1 - v)) .
\]
For $v = 1$ the last term vanishes, so let $v < 1$.
Integrating $s \varphi'(s) \le \gamma \varphi(s)$ over $[1 - v, 1]$ gives $(1 - v) (1 - \varphi(1 - v)) < \gamma v L$.
The inequality is strict since $s > 1 - v$ in the interior of this interval.
Let $w = v \sqrt L$.
Since $\varphi \le 1$ on $[1 - v, 1]$, we have $L \le \sqrt L \le 1$, and thus $v L \le w \le v$.
The lower bound is therefore larger than
\[
    w^2 + \frac{(y + w)^2}{k} + y^2 - \gamma y w = \Big(1 + \frac1k\Big) (y - w)^2 \ge 0 ,
\]
where we use $\gamma = 2 + 4 / k$.

\paragraph{Decreasing total load.}
Suppose that $y = -Z > 0$ and $v = \max_i d_i > 0$.
The negative displacements then sum to at least $v + y$ in absolute value, so $v + y \le 1$.
They belong to at most $k$ users.
Let $w = \varphi(1 + v)$, so $1 \le w \le (1 + v)^\gamma$.
We bound \eqref{eq:aload:C3} from below by a function of $w$, $v$, and $y$.

For a user with displacement $-q < 0$, we have $\varphi(s) \ge s^\gamma$ for $s \le 1$, and hence
\[
    q \int_{1 - q}^1 \varphi(s) \dd s \ge q\, \frac{1 - (1 - q)^{\gamma + 1}}{\gamma + 1}
    \ge \frac{q^2}{1 + \gamma q} .
\]
The second inequality is equivalent to $(1 - q)^{-\gamma} \ge 1 + \gamma q$ for $q < 1$, and it holds for $q = 1$ by continuity.
By the Cauchy--Schwarz inequality, the users with negative displacements together contribute at least
\[
    J = \frac{(v + y)^2}{k + \gamma (v + y)}
\]
to the first sum in \eqref{eq:aload:C3}.
For the user with $d_i = v$, we use $\varphi(s) \ge w (s / (1 + v))^\gamma$ for $1 \le s \le 1 + v$.
Finally, the total load at the best responses is $1 - y$, so the last sum in \eqref{eq:aload:C3} is at least $-y (1 - y) (w - 1)$.
Thus \eqref{eq:aload:C3} is at least
\[
    v w \int_1^{1 + v} \Big(\frac{s}{1 + v}\Big)^\gamma \dd s + y^2 + J - y (1 - y) (w - 1) .
\]
This bound is affine in $w$, so it suffices to show that it is positive at $w = 1$ and at $w = (1 + v)^\gamma$.
At $w = 1$ this is clear.
At $w = (1 + v)^\gamma$ we substitute $k = 4 / (\gamma - 2)$ in $J$ and obtain
\[
    B(\gamma) = v \int_1^{1 + v} s^\gamma \dd s + y - y (1 - y) (1 + v)^\gamma
    + \frac{(\gamma - 2) (v + y)^2}{4 + \gamma (\gamma - 2) (v + y)} .
\]
We show that $B(\gamma) > 0$ for all $\gamma \in [2, 3]$ by reducing the claim to the two endpoints.
The derivative of the last term in $\gamma$ is a positive factor times
\[
    \frac{4 - (\gamma - 2)^2 (v + y)}{[4 + \gamma (\gamma - 2) (v + y)]^2} ,
\]
which is decreasing, so the last term is concave in $\gamma$.
If $B(\gamma) \le 0$, the integral term minus $y (1 - y) (1 + v)^\gamma$ is negative.
Since $(\log s)^2 \le (\log(1 + v))^2$ in the integral, the second derivative of $B$ is then negative as well.
Hence $B$ has no nonpositive minimum in the interior of $[2, 3]$.

For $\gamma = 2$, completing the square shows that
\[
    B(2) = v^2 + v^3 + \frac{v^4}{3} + (1 + v)^2 y^2 - v (2 + v) y > 0 .
\]
For $\gamma = 3$, we multiply $B(3)$ by $4 + 3 (v + y)$.
If $y = v + t$ with $t \ge 0$, the result is a polynomial in $t$ and $v$ with nonnegative coefficients, among them the coefficient $21$ of $v^4$.
If $y = v (1 - t)$ with $0 \le t \le 1$, we divide by $v^2$ and obtain a polynomial of degree four in $v$.
Its coefficients, in the order of increasing powers of $v$, are
\[
\begin{split}
    & 5 t^2, \quad -3 t^3 + 15 t^2 - 3 t, \quad -9 t^3 + 39 t^2 - \tfrac{85}{2} t + 21, \\
    & -9 t^3 + 37 t^2 - 47 t + 23, \quad -3 t^3 + 12 t^2 - \tfrac{63}{4} t + \tfrac{15}{2} .
\end{split}
\]
Since $t^3 \le t^2$, they are at least $5 t^2$, $-3 t$, $5$, $0$, and $0$, respectively.
The polynomial is therefore at least $5 t^2 - 3 t v + 5 v^2$, which is positive for $v > 0$.

\paragraph{Convergence.}
We have shown that the right side of \eqref{eq:aload:C2} is positive at every profile that is not a Nash equilibrium.
It is a continuous function of the profile.
Since the velocities are bounded, it is uniformly continuous in time along a trajectory, and its integral over time is finite.
Hence it tends to zero, and every limit point is a Nash equilibrium.
Since the equilibrium is unique, the trajectory converges to it.

\paragraph{Different speeds.}
Let $\rho = \amin / \amax$ and suppose that $E \le 2 \rho$.
We now use the Nash gap $G_a = \sum_i a_i g_i$ with the speeds as weights.
Let $z_i = a_i d_i$ be the velocity of user $i$'s load on the resource, and let $Z = \sum_i z_i = \dot S$.
The calculation above again gives \eqref{eq:aload:C2}, with $a_i^2 N_i$ in place of $N_i$ and with
\[
    B_e = \sum_i a_i^2 d_i [\ell(S + d_i) - \ell(S)] + Z^2 \ell'(S)
    + Z \sum_i a_i b_i [\ell'(S + d_i) - \ell'(S)] .
\]
We rescale as before, and let $L_i$ be the average of $\varphi$ between $1$ and $1 + d_i$, with $L_i = 1$ if $d_i = 0$.
Then the first two terms become $\sum_i z_i^2 L_i + Z^2$, and we have to bound the last term if some users move against the total.

Suppose first that $Z > 0$, and consider a user with $d_i = -q < 0$.
Since $x_i \le 1$, we have $b_i = x_i - q \le x_i (1 - q)$.
As in the case of an increasing total load above,
\[
    a_i b_i [1 - \varphi(1 - q)] \le E x_i |z_i| L_i \le E x_i |z_i| \sqrt{L_i} .
\]
Suppose next that $Z < 0$, and consider a user with $d_i > 0$.
For $1 \le s \le 1 + d_i$ we have $\varphi(s) \le s^E \le s^2$, so $\varphi'(s) \le E \varphi(s) / s \le E \sqrt{\varphi(s)}$.
By Jensen's inequality,
\[
    a_i b_i [\varphi(1 + d_i) - 1] \le E b_i |z_i| \sqrt{L_i} .
\]
Moreover, $\sum_i a_i b_i = Z + \sum_i a_i x_i < \amax$ in this case, so $\sum_i b_i < 1 / \rho$.

For either sign of $Z$, let $j$ be a user who maximizes $|z_j| \sqrt{L_j}$ among the users who move against the total.
Since $\sum_i x_i = 1$ and $E \le 2 \rho$, the negative contributions to the last term of $B_e$ sum to at most
\[
    2 |Z| \, |z_j| \sqrt{L_j} \le Z^2 + z_j^2 L_j
\]
in absolute value.
At least one other user $i$ moves with the total, and her term $z_i^2 L_i$ is positive.
Hence $B_e > 0$ whenever some $d_i$ is nonzero on the resource, and the trajectory converges as in the case of equal speeds.
\end{proof}

\subsection{Proof of Theorem~\ref{thm:loads}}\label{app:thm:loads:proof}
\begin{proof}
We use the notation of \cref{app:prop:loads:proof}.
For equal speeds and $n \ge 4$, condition~\eqref{eq:degree} implies $p - 1 \le \min\{3, \gamma_n\}$.
Since $s \ell''(s) / \ell'(s) \le p - 1$, convergence follows from \cref{prop:loads}.
For $n \le 3$, condition~\eqref{eq:degree} allows $p - 1 > 3$.
In this case the Nash gap can increase, and we add a correction to it.
We then extend the argument to nearly equal speeds.
Finally, we construct the periodic orbits for $(n - 1) (p - 3) > 4$.

\paragraph{An example in which the Nash gap increases.}
Consider a single resource with $\ell(s) = s^{g + 1} / (g + 1)$, where $g = \gamma_n$ and $n \in \{2, 3\}$, and let $k = n - 1$ and $v > 0$.
Suppose that one user has the load $1 - 2 v$ and the best response $1 - v$, whereas each of the other $k$ users has the load $2 v / k$ and the best response zero.
Then the term $B_e$ in \eqref{eq:aload:C2} is $-30 v^3 + O(v^4)$ for $n = 2$ and $-4 v^3 + O(v^4)$ for $n = 3$.
If the users choose their loads from intervals, we can choose fixed tolls, some of which may be negative, such that the marginal costs at these best responses are zero.
Then $N_i = 0$ for every $i$, and the Nash gap increases if $v$ is small.

\paragraph{Accounting for changes in the best responses.}
To correct the Nash gap, we use not only the velocities of the loads but also those of the best responses.
Write $\ell_e(s) = \ell_e(0) + \sum_g c_{eg} s^{g + 1} / (g + 1)$ with $c_{eg} \ge 0$, and let $\lambda = 3$ for two users and $\lambda = 12$ for three users.
We show that the function
\[
    W = \lambda G + \sum_{e, g} c_{eg} P_{eg}(x_e, b_e)
\]
is nonincreasing along trajectories.
Here $x_e$ and $b_e$ collect the current and the optimal loads on resource $e$, and we choose the functions $P_{eg}$ below.

Consider one resource and one monomial $\ell(s) = s^{g + 1} / (g + 1)$, and suppress their indices.
Let $s_i = S - x_i$ be the total load of the other users, let $T_i = S + d_i$ be the total load if user $i$ alone moves to her best response, and let $R_i = Z - d_i$ be the rate of change of $s_i$.
The derivatives of user $i$'s marginal cost at her best response with respect to her own load and to $s_i$ are
\[
    D_i = (2 T_i + g b_i) T_i^{g - 1} \quad\text{and}\quad
    A_i = (T_i + g b_i) T_i^{g - 1} ,
\]
respectively, where we read $D_i = 2$ and $A_i = 1$ if $g = 0$.
Let $w_i$ be the velocity of $b_i$, and let
\[
    K = \sum_i (D_i w_i^2 + A_i R_i w_i) .
\]
Each term of this sum is the product of the velocities of the marginal cost at the best response and of the best response itself.
Comparing the best responses at two nearby times, we show below that at almost every time, the terms $K$ for the different resources and monomials, weighted by $c_{eg}$, have a nonpositive sum.
The individual terms can have either sign.

Let $B$ be the term $B_e$ in \eqref{eq:aload:C2} for this monomial, and let
\[
    \mathcal R = \sum_i \big(S^g d_i^2 + |d_i|^{g + 2}\big) .
\]
If $g = \gamma_n$, we add to $\mathcal R$ the terms
\[
    S^g Z^2 + g S^{g - 1} Z \sum_i x_i d_i + S^{g - 1} \sum_i |d_i|^3 .
\]
Since \eqref{eq:aload:C1} is nonnegative for $z = d$, we have $\mathcal R > 0$ whenever $d \ne 0$.
We choose the function $P = P_{eg}$ such that
\begin{equation}\label{eq:aload:C9}
    \lambda B + K - P_x \cdot d - P_b \cdot w \ge 10^{-3} \mathcal R
\end{equation}
for all nonnegative vectors $x$ and $b$ with $S > 0$ and all $w \in \R^n$, where $P_x$ and $P_b$ are the gradients of $P$ in $x$ and $b$.
Together with \eqref{eq:aload:C2} and the bound on the sum of the terms $K$, this gives
\begin{equation}\label{eq:aload:W}
    -\dot W \ge \lambda \sum_i N_i + 10^{-3} \sum_{e, g} c_{eg} \mathcal R_{eg} .
\end{equation}

\paragraph{Finding the correction.}
The structure of $P$ follows from \eqref{eq:aload:C9} near a null direction $d$, in which the quadratic terms of $B$ vanish.
If we choose $w = d$, then the displacements $b - x$ stay constant to first order, and all quadratic terms on the left of \eqref{eq:aload:C9} sum to zero.
Since \eqref{eq:aload:C9} has to hold for all $w$, this choice must minimize the quadratic terms.
Setting the derivative in $w_i$ to zero shows that the linear part of $P_{b_i}$ must be $2 D_i d_i + A_i R_i$ there.
In a null direction, each user carries either no load or the whole load, so this determines the linear part of $P_{b_i}$ at $x_i = 0$ and at $x_i = S$.
We found the remaining coefficients below by solving linear inequalities at trial values of $(x, b, w)$, and we verify \eqref{eq:aload:C9} for them exactly.

If $n = 2$ and $g \le 2$, or if $n = 3$ and $g \le 3$, we take $P = 0$.
For the remaining pairs $(n, g)$ with $g \le \gamma_n$, let
\[
    P(x, b) = \sum_i \int_0^{d_i} r (S + r)^{\lceil g / 2 \rceil} H_i(r) \dd r ,
\]
where the power of $S + r$ ensures that $P$ causes no difficulty when $T_i$ tends to zero.
We write $H_i^{n, g}$ for the polynomial $H_i$ and abbreviate $v = x_i$ and $s = s_i$.
If there are three users, let $j$ and $j'$ be the two users other than $i$.
Then
\begin{align*}
    H_i^{3, 4} &= (2 v + 4 s) S + 31 v s + 25 x_j x_{j'} + (28 S - 41 v) r - 14 r^2 , \\
    H_i^{2, 3} &= 5 S + v + 5 r , \\
    H_i^{2, 4} &= 6 S^2 + 5 v s + (18 S - 16 v) r - 2 r^2 , \\
    5 S H_i^{2, 5} &= 26 S^3 + 96 S^2 v - 219 S v^2 + 149 v^3 \\
    &\quad + (211 S^2 - 489 S v + 260 v^2) r - 25 S r^2 , \\
    H_i^{2, 6} &= \big(2 v + \tfrac72 s\big) S^2 + 52 S v s - 40 v^2 s \\
    &\quad + \tfrac12 (119 S^2 - 368 S v + 197 v^2) r + (-86 S + 71 v) r^2 + 15 r^3 .
\end{align*}
In the row for $(2, 5)$, the ratios $v^2 / S$ and $v^3 / S$ are Lipschitz continuous on bounded sets of nonnegative loads if we set them to zero at $S = 0$.

\paragraph{Reducing \eqref{eq:aload:C9} to polynomial inequalities.}
Suppose first that all $T_i$ are positive.
The minimum of $K - P_b \cdot w$ over $w$ is
\[
    -\sum_i \frac{(P_{b_i} - A_i R_i)^2}{4 D_i} .
\]
We insert this value on the left of \eqref{eq:aload:C9}, subtract the right side, and multiply by $\prod_i (2 T_i + g b_i)$ and, if $g = 5$, also by $S^2$.
The powers of $S + r$ in $P$ ensure that this clears all denominators.
Let $q_i = \min\{x_i, b_i\}$, so $x_i = q_i + \max\{-d_i, 0\}$ and $b_i = q_i + \max\{d_i, 0\}$.
For given signs of the displacements, we obtain a homogeneous polynomial in the nonnegative variables $q_i$ and $|d_i|$.
Its degree is $g + 2 + n$, or $g + 4 + n$ if $g = 5$.
By symmetry, only the number of users with $d_i \ge 0$ matters, so there are $n + 1$ polynomials for each pair $(n, g)$ with $n \in \{2, 3\}$ and $0 \le g \le \gamma_n$.
In total, we have to show that $41$ polynomials are nonnegative on the nonnegative orthant.

\paragraph{Checking the polynomials.}
We test whether a homogeneous polynomial is nonnegative on a cone spanned by linearly independent vectors, which we call the generators of the cone.
We write the polynomial as a symmetric multilinear form and evaluate this form at all combinations of generators, with repetitions.
If all these values are nonnegative, then the polynomial is nonnegative on the cone.
Otherwise, we choose two generators $u$ and $u'$ that occur in a combination with a negative value.
We divide the cone into two cones, in which $u'$ and $u$, respectively, are replaced by $u + u'$, and we test each of them.
By multilinearity, the values for the new cones are obtained by adding values for the old cone.

We start with the nonnegative orthant and its unit vectors.
There, up to a common positive factor, the values of the multilinear form are the coefficients of the polynomial multiplied by the factorials of their exponents.
All $41$ polynomials pass this test, and the final subdivisions contain $422$ cones in total.

For reproducibility, we also state how we choose the two generators.
We order the variables as $q_1, \ldots, q_n, |d_1|, \ldots, |d_n|$, where the users with $d_i \ge 0$ come first, and list the combinations by their exponents in ascending lexicographic order.
We take the first combination with the smallest value and consider all pairs of different generators that occur in it.
For each pair, we compute the two values that result if one occurrence of one of the two generators is replaced by the other.
We choose the pair for which the smaller of these two values is largest, and the lexicographically first such pair if there are several.

The left side of \eqref{eq:aload:C9} is continuous in $(x, b)$ for fixed $w$.
Hence \eqref{eq:aload:C9} also holds if some $T_i$ is zero, as long as $S > 0$.

\paragraph{Comparing the best responses at two nearby times.}
It remains to prove the claim about the terms $K$ and to show that we can differentiate $W$ by the chain rule.
This requires some care where $T_i = 0$, since a best response need not be Lipschitz continuous there.
We only consider monomials with $c_{eg} > 0$.

Let $\Delta$ denote the change of a quantity between two times that are $h > 0$ apart.
Let $m_i$ be the vector of user $i$'s marginal costs at her best response.
The optimality conditions at the two times give $\sum_e \Delta m_{ie} \Delta b_{ie} \le 0$.
We write $\Delta m_{ie}$ as an integral along the segment between the two values of $(b_{ie}, s_{ie})$, on which $T_{ie}$ is affine.
Let $M_{ie}$ be the larger of the two values of $T_{ie}$.
For each monomial, the average of $D_i$ along the segment is at least a positive constant times $M_{ie}^g$, and the averages of $D_i$ and $A_i$ are at most a constant times $M_{ie}^g$.
Since $\Delta s_{ie} = O(h)$, the Cauchy--Schwarz inequality therefore gives
\begin{equation}\label{eq:aload:chord}
    \sum_{e, g} c_{eg} M_{ie}^g |\Delta b_{ie}|^2 = O(h^2) .
\end{equation}
Hence $T_{ie}^{1 + g / 2}$ is Lipschitz continuous in time.
Moreover, $b_{ie}$ is locally Lipschitz continuous wherever $T_{ie} > 0$, and everywhere if the delay of the resource has a linear term.
If $T_{ie} = 0$ and the delay has no linear term, we set $w_{ie} = 0$.

We now divide the inequality $\sum_e \Delta m_{ie} \Delta b_{ie} \le 0$ by $h^2$ and let $h$ tend to zero.
This gives the claim about the terms $K$ at almost every time.
Indeed, if $T_{ie} = 0$ and the monomial has $g > 0$, then the term with $D_i$ is nonnegative, so we can drop it, and by \eqref{eq:aload:chord} the term with $A_i$ is $O(M_{ie}^{g / 2})$ after the division and tends to zero.

Next, we differentiate $P$ along the trajectory.
Its derivatives in $x$ are bounded on bounded sets, and $P_{b_i} = O(T_i^{\lceil g / 2 \rceil})$, so by \eqref{eq:aload:chord} $P$ is Lipschitz continuous in time.
We claim that the usual chain rule holds at almost every time with $S > 0$.
We only need to show that at almost every time at which $T_i = 0$ and $g > 0$, the change in $b_i$ contributes $o(h)$ to the change in $P$.
For odd $g$, this follows from \eqref{eq:aload:chord}, since $\lceil g / 2 \rceil > g / 2$.
For even $g$, we use that the nonnegative Lipschitz continuous function $T_i^{1 + g / 2}$ has derivative zero at almost every time at which it vanishes.
We write $\Delta b_i = \Delta T_i - \Delta s_i$.
Since $\int T_i^{g / 2} \, |\dd T_i|$ over the segment equals $|\Delta (T_i^{1 + g / 2})| / (1 + g / 2)$, the contribution of $\Delta T_i$ is $o(h)$.
The contribution of $\Delta s_i = O(h)$ is $o(h)$ as well, since $M_i$ tends to zero.
Finally, at almost every time with $S = 0$ we also have $Z = 0$, so $x = b = 0$ on the resource, and the derivative of $P$ along the trajectory is zero.
This proves \eqref{eq:aload:W} at almost every time.

\paragraph{Convergence for equal speeds.}
The function $W$ is continuous and hence bounded on the compact set of profiles.
The right side of \eqref{eq:aload:W} is a continuous nonnegative function of the profile and vanishes only at the equilibrium.
As in \cref{app:prop:loads:proof}, it follows that every trajectory converges to the equilibrium.

\paragraph{Nearly equal speeds.}
We now show that convergence under \eqref{eq:degree} extends to all speed ratios that are sufficiently close to one, uniformly in the game and in $n$.
For delays of degree at most three, \cref{app:future:cubic} proves convergence for all ratios up to four.
Under \eqref{eq:degree}, larger degrees are possible only if $n \le 5$.
We normalize $\amax = 1$, let $z_i = a_i d_i$ and $Z = \sum_i z_i$, and use the Nash gap with weights $a_i$ and the corresponding terms $B_e$ from the end of \cref{app:prop:loads:proof}.

Suppose first that $n \in \{4, 5\}$, so the degree is at most four.
Consider a resource with $\ell(S) = S^4 / 4$, i.e., $g = 3$.
We claim that $B_e > 0$ for all $d \ne 0$ if the speeds are sufficiently close to one.
Otherwise there is a sequence of profiles with $d \ne 0$ and $B_e \le 0$ for speeds that tend to one.
By homogeneity, we can normalize $S + \|d\| = 1$ and pass to a limit.
By the proof for equal speeds, $d$ must tend to zero, so we can normalize $S = 1$ instead.
For all speeds, the quadratic part of $B_e$ as a function of $z$ is \eqref{eq:aload:C1} with $g = 3$.
Along a subsequence, $z / \|z\|$ must therefore approach a null direction.
This requires $\gamma_n = 3$ and thus $n = 5$, and for some user $j$ we have $x_j \to 1$, $z_j / Z \to -1$, and $z_i / Z \to 1 / 2$ for all $i \ne j$.

For unit speeds, the cubic part of $B_e$ is
\[
    \tfrac32 \sum_i z_i^3 + 3 Z \sum_i z_i^2 + 3 Z \sum_i x_i z_i^2 .
\]
Its coefficients depend continuously on the speeds, so along the sequence it equals $(33 / 4 + o(1)) Z^3$.
If $Z > 0$, this contradicts $B_e \le 0$.
If $Z < 0$, then $x_i + z_i / a_i \ge 0$ gives $x_i \ge (1 / 2 + o(1)) |Z|$ for every $i \ne j$.
Compared with its nonnegative value at $x_j = 1$, the quadratic part of $B_e$ is therefore larger by
\[
    3 Z \sum_{i \ne j} x_i (z_i - z_j) \ge (9 + o(1)) |Z|^3 .
\]
This more than compensates for the negative cubic part, which is again a contradiction.
For the monomials with $g \le 2$, the same argument applies and is simpler, since there is no null direction if $g < \gamma_n$.
Since $B_e$ is linear in the delay function, we can take the smallest tolerance over these finitely many monomials, and convergence for four and five users follows as in \cref{app:prop:loads:proof}.

Now suppose that $n \in \{2, 3\}$.
We also adapt the correction to the speeds.
Let $P_i$ be the summand of user $i$ in the definition of $P$.
We replace $P$ by $P^a = \sum_i a_i P_i$, and in $K$ we let $R_i = Z - z_i$, which is again the rate of change of $s_i$.
For each monomial, we compare the minimum over $w$ of
\[
    \lambda B + K - P_x^a \cdot z - P_b^a \cdot w
\]
with the corresponding minimum for unit speeds.

Consider first small displacements, and normalize $S = 1$.
We compare with unit speeds at the same $x$ and $z$, i.e., with the best responses $x + z$, which are nonnegative since $a_i \le 1$.
The quadratic part of the minimum as a function of $z$ does not depend on the speeds.
Indeed, if we write $P_i = h_i(x) d_i^2 / 2 + O(|d_i|^3)$, then
\[
    P^a_{b_i} = h_i(x) z_i + O(\|z\|^2) , \qquad
    P^a_x \cdot z = -\sum_i h_i(x) z_i^2 + O(\|z\|^3) .
\]
At quadratic order, $T_i = 1$ in the coefficients of $K$, and the quadratic part of $B$ is \eqref{eq:aload:C1}.
Since the $T_i$ are bounded away from zero, the derivatives that enter the Taylor expansion are uniformly bounded, and the minimum changes by $O(\|a - \one\| \, \|z\|^3)$.
The right side of \eqref{eq:aload:C9} absorbs this error, also if $g = \gamma_n$, since $\mathcal R$ then contains the sum of the $|d_i|^3$.

For the other displacements, we normalize $S + \|d\| = 1$ and compare with unit speeds at the same $x$ and $d$.
The minimum changes by $O(\|a - \one\|)$, uniformly in $x$ and $d$.
For $P_x^a$, this holds since the ratios in the row for $(2, 5)$ have bounded derivatives.
For the squares that result from the minimization, it holds since $P_{b_i}^a - A_i R_i$ and its derivatives in the speeds are $O(T_i^{g / 2})$, whereas $D_i \ge 2 T_i^g$.
If $T_i = 0$ and $g > 0$, these squares vanish.
Since the sum of the $|d_i|^{g + 2}$ is bounded away from zero, the right side of \eqref{eq:aload:C9} absorbs the change here as well.

By homogeneity, the minimum is therefore at least a positive constant times $\sum_i |d_i|^{g + 2}$ for all speeds sufficiently close to one.
The bound on the terms $K$ and the chain rule hold as before, and convergence follows.
Since only finitely many pairs $(n, g)$ occur, we can choose one $\delta > 0$ for all of them.

\paragraph{The games for the counterexamples.}
Suppose now that $(n - 1) (p - 3) > 4$, i.e., $g = p - 1 > \gamma_n$.
Then \eqref{eq:aload:C1} is negative in the directions that we called null directions for $g = \gamma_n$.
As in Harks~\cite[Lemma~2, equations (17)--(18), and Section~6.1]{harks2026monotonicity}, we use several copies of a resource on which the loads change in such a direction.
In addition, we slightly rotate the changes of the other users' loads, which allows us to obtain a periodic orbit from a Hopf bifurcation.

Let $k = n - 1$, and let every resource have the delay function $\ell(s) = s^{1 + g}$.
Let $J$ be the rotation of the plane by a quarter turn.
For a small $\epsilon > 0$, let
\[
    \hat B = -\frac2k I + \epsilon J , \qquad \hat A = I + k \hat B = -I + k \epsilon J .
\]
Let $R$ be a parameter close to $R_0 = \gamma_n / g \in (0, 1)$, and choose $P_0, q_0 > 0$ with $P_0 + k q_0 = 1$ and $P_0 - 2 q_0 = R$.

Each user $i$ chooses a vector $y_i$ from a small closed disk around the origin of the plane, which is the same for all users.
There are $4 n$ resources, indexed by $(j, l, \pm)$ with $1 \le j \le n$ and $l \in \{1, 2\}$.
User $i$'s load on resource $(j, l, \pm)$ is
\[
    P_0 \pm (y_i)_l \ \text{ if } i = j \quad\text{and}\quad
    q_0 \pm (\hat B y_i)_l \ \text{ if } i \ne j .
\]
Each user's loads sum to four for every $y_i$, and for small disks all loads are positive.
If all users choose the same vector $u$, then the total load on resource $(j, l, \pm)$ is $1 \pm (\hat A u)_l$.
For $\epsilon = 0$, the change of user $j$'s load on this resource is then the negative of the change $Z$ of the total load, and the loads of the other users change by $2 Z / k$ each, as in a null direction.

To simplify the derivatives, we divide each user's cost by $2 \ell'(1)$.
The game does not change if we relabel the users.
It also does not change if we reverse all vectors $y_i$, since this only exchanges the two resources of each pair.
In particular, the profile $y = 0$ is an equilibrium.
Since each cost is strictly convex in the user's own vector, the best responses are unique.
Near $y = 0$ they are interior and depend analytically on the profile, and by the second symmetry they are odd functions, so the dynamics have no quadratic terms at $y = 0$.

\paragraph{The critical eigenvalues.}
On a resource with total load one, the derivative of a user's marginal cost $\ell(S) + x_i \ell'(S)$ is $\ell'(1) [\delta x_i + (1 + g x_i) \delta S]$, where $\delta x_i$ and $\delta S$ are the changes of her load and of the total load.
Suppose that all users choose the same vector $u$, and differentiate the marginal cost of user $i$ in $y_i$ with respect to $u$ at $u = 0$.
Collecting the contributions of her own four resources and of the others, we obtain
\[
    \hat A^\top \hat A + I + k \hat B^\top \hat B + g (P_0 I + k q_0 \hat B^\top) \hat A
    = \eta I + \omega J ,
\]
where
\[
    \eta = \gamma_n - g R + (k^2 + k + g k^2 q_0) \epsilon^2 , \qquad
    \omega = g k (R + q_0) \epsilon .
\]
If only user $i$ changes her vector, we obtain the Hessian of her cost,
\[
    \kappa I = (2 + g P_0) I + k (2 + g q_0) \hat B^\top \hat B .
\]
By symmetry, the derivatives of her marginal cost with respect to the vectors of the other users are all equal to $((\eta - \kappa) I + \omega J) / k$.
By the implicit function theorem, the derivative of $\dot y_i$ is $-a_i / \kappa$ times the derivative of her marginal cost.

We identify the plane with the complex numbers, so that $J$ becomes multiplication by $\ii$.
For $\epsilon = 0$ and $R = R_0$, we have $\eta = \omega = 0$, and the linearization of the dynamics is the $n \times n$ matrix with entries $-a_i$ on the diagonal and $a_i / k$ elsewhere in row $i$.
It is the product of $\diag(a_i)$ and a negative semidefinite matrix whose kernel is spanned by $\one$.
Hence the eigenvalue zero is simple, with right eigenvector $\one$ and a left eigenvector with entries $a_i^{-1} / \sum_j a_j^{-1}$, and all other eigenvalues are negative.
Let $\kappa_0$ be the value of $\kappa$ for $\epsilon = 0$ and $R = R_0$.
For nearby parameters, the eigenvalue close to zero is
\[
    -\frac{n (\eta + \ii \omega)}{\kappa_0 \sum_j a_j^{-1}} + O\big((|R - R_0| + \epsilon)^2\big) .
\]
Since $\eta$ decreases in $R$, the real part of this eigenvalue has a positive derivative in $R$.
Thus for each small $\epsilon > 0$, the eigenvalue crosses the imaginary axis at some $R_c(\epsilon) = R_0 + O(\epsilon^2)$, with a nonzero imaginary part of order $\epsilon$.
In real coordinates, this gives a simple pair of conjugate eigenvalues, and all other eigenvalues have negative real parts.

\paragraph{The cubic coefficient.}
Since the dynamics have no quadratic terms, the stable directions affect only terms of order higher than three, and the cubic coefficient has the sign of the following average.
We project the cubic terms onto the plane of the critical eigenvalues, and we average their radial component over the unit circle of this plane, in coordinates in which the linear part is a rotation.
This average does not involve a division by the frequency, so we can determine its sign from the limit $\epsilon \to 0$ and $R \to R_0$.
In this limit, the critical plane consists of the profiles in which all users choose the same vector $u$, and the projection is the weighted average with weights $a_i^{-1} / \sum_j a_j^{-1}$.

For $\epsilon = 0$ and $R = R_0$, suppose that all users choose $u$.
The component $l$ of each user's marginal cost then depends only on $s = u_l$.
Adding the contribution of the user's own resources and those of the $k$ other users' resources, which have the coefficient $-2 / k$, we find that it is the odd part of
\[
    \frac{-\ell(1 - s) + [R_0 + (\gamma_n - 1) s] \ell'(1 - s)}{\ell'(1)} .
\]
Since $g R_0 = \gamma_n$, the linear term vanishes, and the coefficient of $s^3$ is
\[
    c = \frac{\ell'''(1)}{6 \ell'(1)} \big[1 + 3 (\gamma_n - 1) - R_0 (g - 2)\big] > 0 .
\]
The marginal cost at $u$ is thus of third order, so the best response of user $i$ differs from $u$ by
\[
    -\frac{c}{\kappa_0} (u_1^3, u_2^3) + o(\|u\|^3) .
\]
The average of $u_1^4 + u_2^4$ over the unit circle is $3 / 4$, so the average described above tends to $-3 n c / (4 \kappa_0 \sum_j a_j^{-1}) < 0$.
Hence for each small $\epsilon > 0$ the Hopf bifurcation is supercritical, and there is a hyperbolic attracting periodic orbit for $R$ slightly larger than $R_c(\epsilon)$.
As $R$ decreases to $R_c(\epsilon)$, this orbit and the best responses along it shrink to the origin.

\paragraph{Uniqueness of the equilibrium.}
Let $F_i$ now denote user $i$'s marginal cost in $y_i$ after the normalization.
We first show that all users choose the same vector at an equilibrium.
If the disks are small and the parameters are close to $\epsilon = 0$ and $R = R_0$, then for some $c_0 > 0$ and all $i \ne j$,
\[
    \langle F_i(y) - F_j(y), y_i - y_j \rangle \ge c_0 \|y_i - y_j\|^2 .
\]
To see this, fix $(y_i + y_j) / 2$ and vary $y_i - y_j$.
By symmetry, $F_i = F_j$ if $y_i = y_j$.
At $y = 0$ and for the limiting parameters, the derivative of $F_i - F_j$ with respect to $y_i - y_j$ is $\kappa_0 (1 + 1 / k) I$, so by continuity its symmetric part is uniformly positive definite, and integrating gives the inequality.
At an equilibrium, user $i$ could choose $y_j$ and user $j$ could choose $y_i$.
Their optimality conditions for these deviations give $\langle F_i(y) - F_j(y), y_i - y_j \rangle \le 0$, so $y_i = y_j$.

Now fix a small $\epsilon > 0$.
If all users choose $u$, their marginal costs equal $\eta u + \omega J u + O(\|u\|^3)$ with $\omega > 0$.
On a sufficiently small disk and for $R$ close to $R_c(\epsilon)$, the marginal cost therefore has a positive inner product with $J u$ for every $u \ne 0$.
Hence it does not vanish, and at a boundary point of the disk it is not normal to the disk.
Thus $y = 0$ is the only equilibrium.

To obtain feasible sets that are polytopes, we replace the disk by an inscribed regular polygon with $m$ sides.
At each boundary point of the polygon, the angle between an outward normal and the vector $u$ from the origin is at most $\pi / m$.
The ratio between the component of the marginal cost in the direction of $J u$ and its norm is bounded away from zero for $u \ne 0$.
For large $m$, the negative marginal cost is therefore not an outward normal at any boundary point, including the vertices, so $y = 0$ remains the only equilibrium.
For $R$ sufficiently close to $R_c(\epsilon)$, the periodic orbit and the best responses along it lie in the interior of the polygon, so the orbit remains an attracting periodic orbit.
Since the Hessians of the costs in the users' own vectors are uniformly positive definite, the best responses are Lipschitz continuous.
By the argument at the start of \cref{sec:failure:hopf}, the trajectories from almost every initial profile do not converge.
\end{proof}

\subsection{An Integral Identity for Future Actions}\label{app:future:identity}

In several proofs, we integrate the inequality~\eqref{eq:future:sign} over all $h > 0$ with a weight that is a power of $h$.
In this subsection we derive an identity for the resulting integral.
We then extend the comparison with future actions to players who have additional convex costs.

As in the example in \cref{sec:future:comparison}, let $D_h x(t) = x(t) - x(t + h) + h \dot x(t)$ for a scalar function $x$ of time, such as a coordinate of a trajectory.
For $0 < \delta < 1$ and $\alpha = 1 + \delta$, let
\[
    \mathcal D x(t) = \int_0^\infty D_h x(t) \frac{\dd h}{h^{1 + \alpha}} .
\]
We only use $\mathcal D x$ if $x$ and $\dot x$ are bounded and $\dot x$ is uniformly H\"older continuous with some exponent $\nu > \delta$.
Then $D_h x(t) = O(\min\{h^{1 + \nu}, h\})$, so the integral converges.
We apply $\mathcal D$ to vectors one coordinate at a time.
By \eqref{eq:future:sign}, $\sum_i m_i(t)^\top \mathcal D x_i(t) \le 0$.

Our goal is to bound the integral of the products $m(t) \, \mathcal D x(t)$ over time, where $m(t)$ is a coordinate of a marginal cost.
The difficulty is that $\mathcal D x(t)$ depends on the whole future of the trajectory.
Following the integral representation of Biswas and Stinga~\cite{biswas2024sharp}, we introduce one more variable $y > 0$ and take a weighted average $u(t, y)$ of the future actions.
The larger $y$ is, the more weight this average puts on later actions, and as $y$ tends to zero it converges to the current action.
The following identity then involves only $u$ and its derivatives at single points $(t, y)$.

\begin{lemma}\label[lemma]{lem:future:identity}
Let $x$ be a scalar function of time such that $x$ and $\dot x$ are bounded and $\dot x$ is uniformly H\"older continuous with some exponent $\nu > \delta$.
For $y > 0$, let
\[
    K(y, h) = \frac{y^\alpha e^{-y / h}}{\Gamma(\alpha) h^{1 + \alpha}} , \qquad
    u(t, y) = \int_0^\infty x(t + h) K(y, h) \dd h , \qquad
    v = u_y , \quad z = u_t , \quad R = u_{yy} .
\]
As $y \to 0$, we have $u(t, y) \to x(t)$ and $\delta v(t, y) \to \dot x(t)$, and for $y > 0$,
\begin{equation}\label{eq:future:pde}
    z = \delta v - y R , \qquad v_t = (\delta - 1) R - y R_y .
\end{equation}
Let $A(t, y)$ be a bounded function that is continuous up to $y = 0$ and continuously differentiable for $y > 0$.
Suppose that, uniformly in $t$, we have $A_y = O(y^{\delta - 1})$ and $A_t = O(y^{\nu - 1})$ as $y \to 0$, and that both are $O(1 / y)$ as $y \to \infty$.
Then for $l < L$,
\begin{align}
    \frac{\alpha}{\Gamma(\alpha)} \int_l^L A(t, 0) \, \mathcal D x(t) \dd t
    &= \frac1\delta \int_l^L \int_0^\infty (y A_y R + A_t v) y^{-\delta} \dd y \dd t
    \notag\\
    &\quad - \frac1\delta \int_0^\infty [A v]_{t = l}^{t = L} \, y^{-\delta} \dd y .
    \label{eq:future:pair}
\end{align}
If $x$ and $A$ are jointly stationary stochastic processes that satisfy these bounds uniformly, we may replace the integrals over time by expectations and omit the last term.
\end{lemma}

\begin{proof}
The substitution $r = y / h$ shows that $\int_0^\infty K \dd h = 1$ and $\int_0^\infty h K \dd h = y / \delta$.
Moreover, $K_h = y K_{yy} - \delta K_y$.
Integrating by parts in $h$ in the formula for $z$ therefore gives the first identity in \eqref{eq:future:pde}, and differentiating this identity in $y$ gives the second.

Next, we expand $u$ and its derivatives as $y \to 0$.
By definition, $x(t + h) = x(t) + h \dot x(t) - D_h x(t)$.
Integrating against $K$, we obtain
\begin{align*}
    u &= x + y \dot x / \delta - y^\alpha \, \mathcal D x / \Gamma(\alpha) + O(y^{1 + \nu}) , \\
    v &= \dot x / \delta - \alpha y^\delta \, \mathcal D x / \Gamma(\alpha) + O(y^\nu) , \qquad
    z = \dot x + O(y^\nu) .
\end{align*}
Here we replaced $e^{-y / h}$ by one in the integral of $D_h x$, and we bound the error with $|1 - e^{-y / h}| \le \min\{1, y / h\}$.
Splitting the integral at $h = y$ gives the stated errors, also for the derivative in $y$.
Similarly, applying $K_y$ to $\dot x(t + h) - \dot x(t)$ gives $v_t = O(y^{\nu - 1})$, and \eqref{eq:future:pde} gives $R = O(y^{\delta - 1})$.
As $y \to \infty$, we have $v, z = O(1 / y)$ and $R, v_t = O(1 / y^2)$, since $x$ is bounded and we can move all derivatives to the kernel.

By \eqref{eq:future:pde},
\[
    \partial_y \big[y^{-\delta} (v - z / \delta)\big] = -y^{-\delta} v_t / \delta .
\]
We multiply by $A$ and integrate, by parts in $y$ on the left and in $t$ on the right, and use $v - z / \delta = y R / \delta$.
By the expansions above, $y^{-\delta} (v - z / \delta)$ converges to $-\alpha \, \mathcal D x / \Gamma(\alpha)$ as $y \to 0$, which gives the left side of \eqref{eq:future:pair}.
The boundary term at infinity is zero.
This proves \eqref{eq:future:pair}.
For stationary processes, we take expectations over a unit time interval, and the expected values of $A v$ at its two ends are equal.
\end{proof}

We will choose for $A$ a marginal cost in which the current action $x$ and the best response $b = x + \tau \dot x$ are replaced by $u$ and $u + \delta \tau v$, respectively.
At $y = 0$ these agree with $x$ and $b$, and the next lemma shows that they are feasible for all $y$.

\begin{lemma}\label[lemma]{lem:future:feasible}
If $x(t)$ and $x(t) + \tau \dot x(t)$ belong to a closed convex set for all $t$, then so does $u(t, y) + \delta \tau v(t, y)$ for every $y > 0$.
\end{lemma}

\begin{proof}
Since a closed convex set is an intersection of half-spaces and $K$ integrates to one, it suffices to show that $u + \delta \tau v \ge 0$ if $x$ is a scalar function and $x$ and $x + \tau \dot x$ are nonnegative.
We have
\[
    u + \delta \tau v = \int_0^\infty x(t + h) K(y, h)
    \big[1 + \delta \tau (\alpha / y - 1 / h)\big] \dd h .
\]
Consider the probability density of $h$ that is proportional to $K(y, h) e^{-h / \tau}$, and write $\E$ for the expectation under this density.
Then the integral above is a positive constant times the expectation of the product of $e^{h / \tau} x(t + h)$ and the term in brackets.
Both factors are nondecreasing in $h$, the first one because $x + \tau \dot x \ge 0$.
Hence they are nonnegatively correlated.
Since the first factor is nonnegative, it remains to show that the term in brackets has a nonnegative expectation.
After the substitution $h = y s$, we can differentiate the integral of $K(y, h) e^{-h / \tau}$ in $y$ and find that this expectation is $1 - \delta \E[h] / y$.
Under the density $K$, the mean of $h$ is $y / \delta$, and the decreasing factor $e^{-h / \tau}$ can only reduce it.
Thus $1 - \delta \E[h] / y \ge 0$.
\end{proof}

\paragraph{Convex private costs.}
We now extend the comparison in \cref{lem:future} to a player whose cost is the sum of a differentiable part and an additional continuous convex cost $C_i$ of her own action.
In this case we let $m_i(t)$ be the gradient of the differentiable part at her best response.
The difference between the best response and the action $y_i(t, h)$ in \cref{lem:future} can be written as
\begin{align}
    \frac{h}{\tau_i} \big(b_i(t) - y_i(t, h)\big)
    &= (h / \tau_i - 1 + e^{-h / \tau_i}) (b_i(t) - x_i(t)) \notag\\
    &\quad + \int_0^h e^{-(h - s) / \tau_i}
    (b_i(t) - b_i(t + s)) \frac{\dd s}{\tau_i} . \label{eq:future}
\end{align}
This follows from \eqref{eq:average}.
Thus we can compare $b_i(t)$ separately with the current action and with the future best responses.
We integrate both comparisons over a time interval $[l, L]$.
The private cost then enters only through its values at the ends of the interval and during the $h$ units of time after each of them.

\begin{lemma}\label[lemma]{lem:future:ends}
Fix a player and suppress her index.
Let $b$ be a measurable function of time with feasible values, and let $x$ be an absolutely continuous function with feasible values such that $\tau \dot x = b - x$ almost everywhere.
Let $C$ be a continuous convex function of the player's action, and let $m$ be a bounded measurable function such that for almost every $t \in [l, L]$ and every feasible action $w$,
\[
    m(t)^\top (b(t) - w) \le C(w) - C(b(t)) .
\]
For $h > 0$, let
\[
    E(t, h) = \int_0^h (1 - e^{-(h - s) / \tau})
    \big(C(b(t + s)) - C(x(t))\big) \dd s .
\]
Then
\begin{equation}\label{eq:future:ends}
    \int_l^L m(t)^\top \big(x(t) - x(t + h) + h \dot x(t)\big) \dd t
    \le E(L, h) - E(l, h) .
\end{equation}
\end{lemma}

The assumption on $m$ concerns only the interval $[l, L]$, so we can choose $b$ after time $L$ as we like.
In particular, if we let $b(t) = x(L)$ for all $t > L$, then $x$ stays constant after $L$ and $E(L, h) = 0$.

\begin{proof}
Let $p(t) = C(x(t))$ and $q(t) = C(b(t))$.
We take the inner product of \eqref{eq:future} with $m(t)$, apply the assumption to both terms on the right, and integrate over $[l, L]$.
This leads to integrals of $p(t) - q(t)$ and of $q(t + s) - q(t)$.

By Jensen's inequality and \eqref{eq:average},
\[
    p(t) \le e^{-(t - l) / \tau} p(l)
    + \int_l^t e^{-(t - r) / \tau} q(r) \frac{\dd r}{\tau} .
\]
Integrating this bound over $[l, L]$ and adding $\tau$ times the bound at $t = L$, we obtain
\[
    \int_l^L (p(t) - q(t)) \dd t \le \tau \big(p(l) - p(L)\big) .
\]
For the other integral, we have
\[
    \int_l^L (q(t + s) - q(t)) \dd t
    = \int_0^s (q(L + r) - q(l + r)) \dd r .
\]
When we integrate this over $s$ with the weight in \eqref{eq:future}, the difference $q(L + r) - q(l + r)$ receives the weight
\[
    \int_r^h e^{-(h - s) / \tau} \frac{\dd s}{\tau} = 1 - e^{-(h - r) / \tau} .
\]
The integral of this weight over $0 \le r \le h$ is $h - \tau (1 - e^{-h / \tau})$, which is also the coefficient of $p(l) - p(L)$ in the bound for the first term.
Adding the two bounds gives \eqref{eq:future:ends}.
\end{proof}

\paragraph{Averaging over the limit set.}
Instead of estimating the terms at the ends of an interval, we can average over the limit set of a trajectory.
Suppose that the best responses are single-valued and Lipschitz continuous on this set.
Then there is a stationary probability distribution on the limit set, i.e., a distribution that is invariant under the dynamics.
To see this, consider the averages over the time interval $[0, T]$ along a trajectory in the limit set.
By compactness, they have a weakly convergent subsequence as $T \to \infty$.
Shifting time by a fixed amount changes the average of a continuous function only by $O(1 / T)$, so the limit is invariant.
If we draw the initial profile from a stationary distribution, the trajectory becomes a stationary process, and we write $\E$ for the expectation over this process.

Suppose that player $i$ has a continuous convex cost $C_i$ of her own action, and that the gradient $m_i$ of the other part of her cost at her best response is continuous on the limit set.
Then for every stationary distribution,
\begin{equation}\label{eq:future:stationary}
    \sum_i \E[m_i^\top \mathcal D x_i] \le 0 .
\end{equation}
This inequality takes the place of \eqref{eq:future:sign}.
Indeed, the optimality of $b_i$ and the convexity of $C_i$ imply the assumption of \cref{lem:future:ends} for $m_i$.
We apply the lemma to the actual trajectory, also after time $L$.
For each $h$, the two terms on the right of \eqref{eq:future:ends} have the same expectation by stationarity, so the expectation of $m_i^\top D_h x_i$ is at most zero.
Integrating over $h$ gives \eqref{eq:future:stationary}, where the integral converges absolutely since the velocities are Lipschitz continuous.

In the applications, we show that \eqref{eq:future:stationary} forces every stationary distribution to be supported on equilibria.
Then the limit set contains an equilibrium, and if this equilibrium is locally attracting, the trajectory converges to it.

\subsection{Proof of Theorem~\ref{thm:future:loads} for Quadratic Delays}\label{app:thm:future:loads:proof}

\begin{proof}
We prove convergence for delays of degree at most two, and we prove the exponential rates in \cref{app:rates:quadratic}.
Let $\ell_e(S) = \lambda_e S + \beta_e S^2 / 2$ be the delay on resource $e$, where $\lambda_e, \beta_e \ge 0$ and $\lambda_e + \beta_e > 0$.
We include the constant terms of the delays and the tolls in the convex private costs $C_i(x_i)$.
Each user's cost is strictly convex in her own loads, so her best response is unique and continuous.
At a profile $x$, let $F_i(x)$ be the gradient of user $i$'s cost without $C_i$, and let $m_i = F_i(b_i, x_{-i})$.

\paragraph{The equilibrium.}
Best responses are continuous, so an equilibrium exists.
To see that it is unique, consider a resource with total load $S$ and omit its index.
In a direction $w$ with $W = \sum_i w_i$, the contribution of this resource to the quadratic form of the derivative of $F$ is
\[
    (\lambda + \beta S) \Big(W^2 + \sum_i w_i^2\Big) + \beta W \sum_i x_i w_i
    \ge \frac12 (\lambda + \beta S) \Big(W^2 + \sum_i w_i^2\Big) .
\]
On the segment between two profiles, the total load on every resource whose loads change is positive at interior points.
Integrating the quadratic form along the segment therefore shows that $F$ is strictly monotone.
At two different equilibria, the optimality conditions would contradict this, since the private costs cancel when we add them.
Let $p$ be the unique equilibrium, and let $m_i^* = F_i(p)$.

\paragraph{The estimate.}
Let $I$ be the set of resources on which the derivative of the delay is positive at the equilibrium load, and let $J$ be the set of the other resources.
On a resource in $J$, the equilibrium load is zero and the delay is purely quadratic.
Thus the cost is cubic in the loads, and we measure the distance to the equilibrium by cubes on these resources.
Let
\begin{align*}
    P_i(w) &= C_i(w) - C_i(p_i) + (m_i^*)^\top (w - p_i), \\
    D(x) &= \|x_I - p_I\|^2 + \sum_{e \in J, i} x_{ie}^3 + \sum_i P_i(x_i), \qquad
    M(l) = \sup_{t \ge l} D(x(t)).
\end{align*}
By the optimality of $p_i$, the function $P_i$ is nonnegative on user $i$'s feasible set.

We use \cref{lem:future:identity} with $\delta = 31 / 50$.
Let $u_{ie}$ be the average of $x_{ie}$ in this lemma, and let $v_{ie} = \partial_y u_{ie}$ and $U_e = \sum_i u_{ie}$.
We will prove that for $0 \le l < L$,
\begin{equation}\label{eq:future:energy}
    \sum_{e,i} \int_l^L \int_0^\infty
    (\lambda_e + \beta_e U_e) v_{ie}^2 \, y^{-\delta} \dd y \dd t \le C M(l) .
\end{equation}
Here and below, $C$ denotes a constant that may change from line to line.
It can depend on the game and the speeds, but not on the time interval.
Since $\delta v_{ie}(t, 0) = \dot x_{ie}(t)$, this estimate rules out persistent motion, as we show at the end of the proof.
In \cref{app:rates:quadratic} we use that the right side depends on the distance to the equilibrium to obtain exponential rates, even if the derivative of a delay vanishes at the equilibrium.

\paragraph{Comparisons with the equilibrium.}
We first bound the distances of the best responses and of the actions from the equilibrium.
By the optimality of the best response,
\[
    (m_i - m_i^*)^\top (b_i - p_i) + P_i(b_i) \le 0 .
\]
On a resource in $I$, we average the derivative of user $i$'s marginal cost in her own load along the segment from $p$ to $(b_i, x_{-i})$.
This average is bounded below by a positive constant, since the derivative is at least twice the derivative of the delay, which is affine in the total load and positive at $p$.
On a resource in $J$, we have $p_{ie} = m_{ie}^* = 0$ and $m_{ie} \ge \beta_e b_{ie}^2 / 2$.
On $I$, the changes in the other users' loads contribute at most $C \|x_I - p_I\| \|b_I - p_I\|$.
Completing the square, we obtain
\begin{equation}\label{eq:future:reply}
    \|b_I - p_I\|^2 + \sum_{e \in J, i} b_{ie}^3 + \sum_i P_i(b_i)
    \le C \|x_I - p_I\|^2 .
\end{equation}
We also have
\begin{equation}\label{eq:future:velocity}
    \|x_I - p_I\|^2 + \sum_{e \in J, i} b_{ie}^3 + \sum_i P_i(b_i)
    \le C \|\dot x_I\|^2 .
\end{equation}
To see this, we replace $m_i$ by $F_i(x)$ and $b_i - p_i$ by $x_i - p_i$ on the resources in $I$ in the optimality conditions.
Since the derivatives are bounded, the total error is at most $C (\|x_I - p_I\| + \|b_I - x_I\|) \|b_I - x_I\|$.
By the lower bound on the quadratic form above, the resulting sum over the users and the resources in $I$ is at least a positive constant times $\|x_I - p_I\|^2$.
We complete the square again and use $b_i - x_i = \tau_i \dot x_i$.

Finally, we apply Jensen's inequality to the cubes and to $P_i$ in \eqref{eq:average} and integrate over time.
Together with \eqref{eq:future:velocity}, this gives
\begin{equation}\label{eq:future:integral}
    \int_l^L D(x(t)) \dd t \le C \left(D(x(l)) + \int_l^L \|\dot x_I(t)\|^2 \dd t\right) .
\end{equation}

\paragraph{Regularity of the best responses.}
Let $\Delta$ denote the difference of a quantity between two profiles.
Let $s_{ie} = S_e - x_{ie}$, and let $L_{ie}$ be the larger of the two values of $s_{ie} + b_{ie}$.
We add the optimality conditions of user $i$ at the two profiles, so the private costs cancel.
Along the segment between the two values of $(s_{ie}, b_{ie})$, the average derivative of the marginal cost in $b_{ie}$ is at least $\lambda_e + \beta_e L_{ie}$, and the derivative in $s_{ie}$ is at most twice this quantity.
By the Cauchy--Schwarz inequality,
\begin{equation}\label{eq:future:holder}
    \sum_e (\lambda_e + \beta_e L_{ie}) |\Delta b_{ie}|^2
    \le 4 \sum_e (\lambda_e + \beta_e L_{ie}) |\Delta s_{ie}|^2 .
\end{equation}
Since $|\Delta b_{ie}| \le L_{ie}$ and the loads are Lipschitz continuous in time, the best responses and hence $\dot x$ are uniformly H\"older continuous in time with exponent $2 / 3 > \delta$.

\paragraph{The upper bound.}
We apply \cref{lem:future:ends} with $m_i - m_i^*$ in place of $m_i$ and with the private cost $P_i$, since moving a linear term from the marginal cost to the private cost does not change the optimality condition.
We use the actual trajectory after time $L$.
By \eqref{eq:future:reply} and the definition of $M(l)$, both $P_i(b_i(t))$ and $P_i(x_i(t))$ are at most $C M(l)$ for $t \ge l$.
Hence each of the two terms on the right of \eqref{eq:future:ends} is at most
\[
    C M(l) \int_0^h (1 - e^{-(h - s) / \tau_i}) \dd s \le C M(l) \min\{h^2, h\}
\]
in absolute value.
This bound is integrable with the weight $h^{-1 - \alpha}$ since $1 < \alpha < 2$, so
\begin{equation}\label{eq:future:upper}
    \frac{\alpha}{\Gamma(\alpha)} \sum_i \int_l^L
    (m_i - m_i^*)^\top \mathcal D x_i \dd t \le C M(l) .
\end{equation}

\paragraph{The contribution of one resource.}
We now evaluate the left side of \eqref{eq:future:upper} using \eqref{eq:future:pair}.
We consider one resource and omit its index.
Let $z_i = \partial_t u_i$, $R_i = \partial_{yy} u_i$, $U = \sum_i u_i$, and $V = \partial_y U$, and let $\dd \mu = y^{-\delta} \dd y \dd t$ on $(0, \infty) \times [l, L]$.
The difference $m_i - m_i^*$ is a polynomial in the loads and in $\dot x_i$.
For the function $A$ in \eqref{eq:future:pair}, we take this polynomial with each $x_j$ replaced by $u_j$ and with $\dot x_i$ replaced by $\delta v_i$.

We first bound the terms at the two ends of the time interval.
Let $\xi = M(l)^{1/2}$ for a resource in $I$ and $\xi = M(l)^{1/3}$ for a resource in $J$.
By \eqref{eq:future:reply}, the loads and the best responses differ from the equilibrium loads by at most $C \xi$ for $t \ge l$.
Hence
\[
    |u_i - p_i| \le C \xi , \qquad
    |v_i| + |z_i| \le \frac{C \xi}{1 + y} .
\]
For small $y$, the second bound follows from the bound on the velocities, and for large $y$ we subtract $p_i$ from the loads before we differentiate the kernel.
Therefore $A$ is $O(\xi)$ on a resource in $I$ and $O(\xi^2)$ on a resource in $J$, and the last term in \eqref{eq:future:pair} is $O(M(l))$.
In the same way, all terms at the ends of the time interval that we omit below are $O(M(l))$.

We need the delay $S$ only on resources with $\lambda_e > 0$, which belong to $I$.
The marginal cost at the best response is $S + x_i + 2 \tau_i \dot x_i$, so $A$ is equal to $U + u_i + 2 \delta \tau_i v_i$ minus the value of $S + x_i$ at the equilibrium.
We insert this in \eqref{eq:future:pair}, sum over the users, and use $z_i = \delta v_i - y R_i$.
Since the time derivative of $v_i^2$ integrates to a term at the ends, we obtain
\[
    \int \Big(V^2 + \sum_i v_i^2 + 2 \sum_i \tau_i y R_i^2\Big) \dd \mu + O(M(l)) .
\]

For the delay $S^2 / 2$, the marginal cost is displayed after \cref{thm:future:loads}.
Its first two terms, $S^2 / 2 + S x_i$, contribute
\begin{equation}\label{eq:future:quadratic}
    \int \bigg[U V^2 + U \sum_i v_i^2
    + \frac1\delta \sum_i u_i (y R_i V + v_i U_t)\bigg] \dd \mu .
\end{equation}
Let $w_i = 2 U + u_i$.
The other two terms, $(2 S + x_i) \tau_i \dot x_i$ and $3 \tau_i^2 \dot x_i^2 / 2$, contribute
\begin{equation}\label{eq:future:correction}
    \tau_i \int \big(y w_i R_i^2 + y (\partial_y w_i) v_i R_i + (\partial_t w_i) v_i^2 / 2\big) \dd \mu
    \quad\text{and}\quad
    3 \delta \tau_i^2 \int y v_i R_i^2 \dd \mu ,
\end{equation}
respectively, up to terms of order $M(l)$ at the ends.
For the first one, we take $A = \delta \tau_i w_i v_i$ and integrate the term with $w_i v_i \partial_t v_i$ by parts in time.
For the second one, we take $A = 3 \delta^2 \tau_i^2 v_i^2 / 2$ and use that $3 v_i^2 \partial_t v_i$ is the time derivative of $v_i^3$.

The terms $U V^2$ and $U \sum_i v_i^2$ in \eqref{eq:future:quadratic} have the desired sign.
Some of the other terms can be negative, particularly the last term in \eqref{eq:future:correction} when a slow user reduces her load.
The next lemma controls them.

\begin{lemma}\label[lemma]{lem:future:quadratic}
The sum of \eqref{eq:future:quadratic} and the terms \eqref{eq:future:correction} for all users is at least
\[
    10^{-6} \int U \Big(V^2 + \sum_i v_i^2\Big) \dd \mu - C M(l) .
\]
\end{lemma}

We prove this lemma in \cref{app:future:polynomial}.
We multiply the bounds for the delays $S$ and $S^2 / 2$ by $\lambda_e$ and $\beta_e$, respectively, and sum them over the resources.
Together with \eqref{eq:future:upper}, this gives \eqref{eq:future:energy}.

\paragraph{Convergence.}
By \eqref{eq:future:energy}, the integral over all $t \ge 0$ is finite.
Consider a limit point of the trajectory.
By \eqref{eq:future:holder}, if we shift time by a suitable sequence that tends to infinity, the trajectories and their velocities converge uniformly on bounded time intervals to a complete trajectory through this limit point and its velocity.
For each $y > 0$, the averages $u_{ie}$ and their derivatives converge as well by dominated convergence.
Since the integral in \eqref{eq:future:energy} over the shifted intervals tends to zero, the limiting trajectory satisfies $(\lambda_e + \beta_e U_e) v_{ie}^2 = 0$ for all $t$ and all $y > 0$.
If $U_e = 0$ at some $(t, y)$, then all loads on resource $e$ are zero from time $t$ on, so $v_{ie}(t, y) = 0$ in this case as well.
Letting $y$ tend to zero shows that the velocities of the limiting trajectory are zero.
Hence every limit point is an equilibrium, and the trajectory converges to the unique equilibrium.
\end{proof}

\subsubsection{The Polynomial Inequality}\label{app:future:polynomial}

\begin{proof}[Proof of \cref{lem:future:quadratic}]
We divide the integrand into contributions of the individual users.
Each contribution depends only on the user's own averaged load, the averaged total, and their derivatives, so the number of variables does not depend on the number of users.
Since a contribution can be negative, we add terms whose integrals depend only on the ends of the time interval.
With these terms, each contribution has the desired lower bound, which we verify by an exact computation.

We can assume that all loads on the resource are positive.
Otherwise, we add a constant $\zeta > 0$ to each load and to each best response on this resource, which preserves the relation $b_i = x_i + \tau_i \dot x_i$, and let $\zeta$ tend to zero at the end.
We make this change only in the integrals \eqref{eq:future:quadratic} and \eqref{eq:future:correction}, and not in \eqref{eq:future:upper}.

\paragraph{One user's contribution.}
We fix a user, omit her index, and write $\tau = 1 / a_i$, $u = u_i$, $v = u_y$, and $R = u_{yy}$.
Let
\[
    \begin{gathered}
        s = \frac{u}{U} , \quad q = \frac{y v}{u} , \quad z = \frac{y u_t}{u} , \quad
        W = \frac{y V}{U} , \quad Q = \frac{y U_t}{U} , \\
        r = \frac{y R}{v} , \quad \kappa = \frac{\tau u}{y U} , \quad \eta = \kappa q^2 .
    \end{gathered}
\]
Thus $s$ is her share of the total, $q$ and $z$ are normalized derivatives of her averaged load, and $W$ and $Q$ are those of the total.
In this proof, $z$ always denotes the normalized derivative.
By \eqref{eq:future:pde}, $q r = \delta q - z$.
At $q = 0$, we define products that contain $r$ by continuity, keeping $\kappa$ and $z$ fixed.

We assign a fraction $s$ of the term $U V^2$ in \eqref{eq:future:quadratic} to the user.
Then her contribution to the sum of \eqref{eq:future:quadratic} and \eqref{eq:future:correction} is the integral of $s U^3 E / y^2$ against $\dd \mu$, where
\begin{align*}
    E ={}& W^2 + s \left(q^2 + \frac{W q r + Q q}{\delta}\right)\\
    &+ \eta \left[(2 + s) r^2 + 2 W r + Q + s (q r + z / 2)\right]
    + 3 \delta \eta^2 r^2 / q .
\end{align*}

\paragraph{Bounds on the variables.}
Consider the probability density of $h$ that is proportional to $x(t + h) K(y, h)$, and let $\omega = y / h$.
Differentiating the kernel, and integrating by parts in $h$ for $u_t$, we obtain
\[
    q = \alpha - \E[\omega] , \qquad z = \E[(1 + \alpha) \omega - \omega^2] .
\]
Moreover, $u + \tau u_t \ge 0$ since $x + \tau \dot x \ge 0$.
With Jensen's inequality, it follows that
\begin{equation}\label{eq:future:domain}
    q \le \alpha , \qquad -s / \kappa \le z \le (\alpha - q) (1 + q) .
\end{equation}

If $q < 0$, we need one more bound.
Since $e^{h / \tau} x(t + h)$ is nondecreasing in $h$, the mean of $\omega$ does not decrease if we replace $x(t + h)$ by $e^{-h / \tau}$ in the density.
Under the new density, whose expectation we denote by $\E'$, we therefore have $\E'[\omega] - \alpha \ge |q|$.
The new density of $\omega$ at $j > 0$ is proportional to $j^{\alpha - 1} \exp(-j - y / (\tau j))$.
Integrating the derivative of this density, and the derivative of $j$ times this density, gives
\[
    1 = \delta \E'[1 / \omega] + (y / \tau) \E'[1 / \omega^2] , \qquad
    \E'[\omega] - \alpha = (y / \tau) \E'[1 / \omega] .
\]
We multiply the first equation by $y / \tau$ and use $\E'[1 / \omega^2] \ge \E'[1 / \omega]^2$ and the second equation.
This gives $|q| (\delta + |q|) \le y / \tau$.
Since $\eta = \tau s q^2 / y$, it follows that $\eta \le s |q| / (\delta + |q|)$.

\paragraph{Adding derivatives.}
For a smooth function $f(s, q, \kappa, W)$, let $D_s f = s f_s$, $D_q f = q f_q$, $D_\kappa f = \kappa f_\kappa$, and
\[
    \mathcal Y f = (q - W) D_s f + (1 + r - q) D_q f + (q - 1 - W) D_\kappa f
    + (\alpha W - W^2 - Q) f_W .
\]
By the definitions of the variables and \eqref{eq:future:pde}, $\mathcal Y f$ is the derivative of $f$ with respect to $\log y$.
Let
\begin{align*}
    N_f ={}& [2 f - D_s f - D_\kappa f - W f_W] Q + [f + D_s f - D_q f + D_\kappa f] z \\
    &+ r [(2 W + q - 1 - r) D_q f + \mathcal Y D_q f]
    + (\delta W - Q) [(W + q) f_W + \mathcal Y f_W], \\
    M_g ={}& (2 W + q - \alpha) g + \mathcal Y g .
\end{align*}
We can add $M_g$ and $N_f$ to $E$ without changing the integrals except for boundary terms.
Indeed,
\[
    \frac{s U^3}{y^2} M_g \, y^{-\delta} = \partial_y \Big(\frac{U^2 u g}{y^{1 + \delta}}\Big) ,
\]
so the integral of $s U^3 M_g / y^2$ against $\dd \mu$ contains only boundary terms in $y$.
Let $F = U^2 u f / y$.
If the boundary terms in $y$ vanish, then the integral of $s U^3 N_f / y^2$ against $\dd \mu$ is the difference between the values of $\int_0^\infty F y^{-\delta} \dd y$ at the two ends of the time interval.
To see this, we regard $F$ as a function of $u$, $v$, $U$, $V$, and $y$, and differentiate it in time.
By \eqref{eq:future:pde}, $v_t = -y^\delta \partial_y (y^{1 - \delta} R)$, so integrating the term $F_v v_t y^{-\delta}$ by parts in $y$ replaces $v_t F_v$ by $y R \, \partial_y F_v$.
The term with $V_t$ is similar, and the chain rule gives the formula for $N_f$.
We check at the end of this subsection that the boundary terms vanish for the functions below.

Let $\theta = 1 / 2 + \alpha / 3$, $\sigma^2 = \theta^2 - \alpha^2 / 3$, $X = Q - \theta W$, and $Y = z - \theta q$.
We first add to $E$ the expression
\begin{equation}\label{eq:future:static}
    c (X^2 - \sigma^2 W^2) + b s [Y^2 + 2 X Y - \sigma^2 (q^2 + 2 W q)]
    + e s^2 (Y^2 - \sigma^2 q^2) ,
\end{equation}
where $(c, b, e) = 10^{-7} (12461779, 6103639, 7612593)$.
After summing over the users, its integral depends only on the ends of the time interval.
To see this, consider first a single user who carries the total load, i.e., let $u = U$, $q = W$, and $z = Q$.
In this case, substitution gives
\[
    X^2 - \sigma^2 W^2 = N_{W^2} / 2 + (\alpha / 3 - \delta) M_{W^2} - M_{W^3} / 6 .
\]
With the factor $U^3 / y^2$, the left side is cubic in $U$ and its derivatives.
We replace $U$ by $U + \rho u$ and compare the coefficients of the powers of $\rho$.
The coefficients of $\rho^2$ and $\rho^3$ give the other two expressions in \eqref{eq:future:static}, together with their factors.
The integral of \eqref{eq:future:static} is therefore the difference between the values at the two ends of the integral over $y$, with weight $y^{-\delta}$, of
\[
    \frac y2 \bigg[c U V^2 + \sum_i \big(b (U v_i^2 + 2 u_i V v_i) + e u_i v_i^2\big)\bigg] .
\]

For $q > 0$, we also add the following terms to $E$.
Each tuple $(i, j, w, h, k, \lambda, n_f, n_g)$ in \cref{tab:quadratic:coefficients} contributes $10^{-7} (n_f N_A + n_g M_A)$, where
\[
    A = \frac{s^i q^j W^w \eta^h H_k(t_*)}{1 + \lambda q} , \qquad
    t_* = \frac{\eta}{2 / 25 + \eta} , \qquad H_{-1}(t_*) = 1 , \quad
    H_k(t_*) = (1 - t_*) t_*^k \quad (k \ge 0) .
\]
We extend each function $A$ by zero to $q \le 0$.
Since $q^j \eta^h = \kappa^h q^{2 h + j}$, this extension is smooth enough.
Indeed, $2 h + j \ge 3$ for all tuples with $n_f \ne 0$, so the extension is twice continuously differentiable, and $2 h + j \ge 2$ for all tuples with $n_g \ne 0$, so it is continuously differentiable.

\begin{table}[!htbp]
\centering
\setlength{\tabcolsep}{3.5pt}
\renewcommand{\arraystretch}{1.12}
\begin{tabular}{@{}rrrrrrrr@{\qquad}rrrrrrrr@{}}
    \toprule
    $i$ & $j$ & $w$ & $h$ & $k$ & $\lambda$ & $n_f$ & $n_g$ & $i$ & $j$ & $w$ & $h$ & $k$ & $\lambda$ & $n_f$ & $n_g$ \\
    \cmidrule{1-8}\cmidrule{9-16}
    $0$ & $0$ & $0$ & $2$ & $-1$ & $0$ & $-14538115$ & $-9075456$ & $0$ & $1$ & $1$ & $1$ & $-1$ & $0$ & $-523169$ & $-9938606$ \\
    $0$ & $0$ & $0$ & $2$ & $-1$ & $2$ & $28663383$ & $21360873$ & $0$ & $1$ & $1$ & $1$ & $-1$ & $2$ & $1850012$ & $22200338$ \\
    $0$ & $0$ & $0$ & $2$ & $-1$ & $5$ & $-10138483$ & $-10715941$ & $0$ & $1$ & $1$ & $1$ & $-1$ & $5$ & $-3399422$ & $-11788295$ \\
    $0$ & $0$ & $0$ & $2$ & $-1$ & $20$ & $-3243719$ & $4284839$ & $0$ & $1$ & $1$ & $1$ & $-1$ & $20$ & $14765099$ & $-177758249$ \\
    $0$ & $0$ & $0$ & $2$ & $-1$ & $100$ & $53222710$ & $2241254$ & $0$ & $1$ & $1$ & $1$ & $-1$ & $100$ & $34090866$ & $-131481577$ \\[2pt]
    $0$ & $0$ & $0$ & $2$ & $-1$ & $1000$ & $82494360$ & $731371$ & $0$ & $1$ & $1$ & $1$ & $-1$ & $1000$ & $14727387$ & $-17812266$ \\
    $0$ & $0$ & $0$ & $2$ & $0$ & $0$ & $4093348$ & $-4059019$ & $0$ & $2$ & $0$ & $1$ & $-1$ & $0$ & $1986656$ & $-5802449$ \\
    $0$ & $0$ & $0$ & $2$ & $0$ & $5$ & $-6825177$ & $13886561$ & $0$ & $2$ & $0$ & $2$ & $-1$ & $0$ & $3331047$ & $-9097541$ \\
    $0$ & $0$ & $0$ & $2$ & $0$ & $20$ & $-52828911$ & $-4675119$ & $0$ & $2$ & $0$ & $2$ & $0$ & $0$ & $-30647330$ & $17713247$ \\
    $0$ & $0$ & $0$ & $2$ & $0$ & $100$ & $-52252359$ & $-4931077$ & $0$ & $2$ & $0$ & $2$ & $1$ & $0$ & $5475148$ & $45669616$ \\[2pt]
    $0$ & $0$ & $0$ & $2$ & $1$ & $0$ & $5566146$ & $12325745$ & $0$ & $2$ & $0$ & $2$ & $2$ & $0$ & $-11514838$ & $3062833$ \\
    $0$ & $0$ & $0$ & $2$ & $1$ & $5$ & $-21049351$ & $-32285694$ & $0$ & $2$ & $1$ & $1$ & $-1$ & $0$ & $334806$ & $3669702$ \\
    $0$ & $0$ & $0$ & $2$ & $1$ & $20$ & $-12124255$ & $3444271$ & $0$ & $3$ & $0$ & $1$ & $-1$ & $0$ & $-610398$ & $1502378$ \\
    $0$ & $0$ & $0$ & $2$ & $1$ & $100$ & $33166941$ & $16554005$ & $0$ & $3$ & $0$ & $2$ & $-1$ & $0$ & $-1090334$ & $1763255$ \\
    $0$ & $0$ & $0$ & $2$ & $2$ & $0$ & $-31506865$ & $598681$ & $0$ & $3$ & $0$ & $2$ & $0$ & $0$ & $25013946$ & $-33422251$ \\[2pt]
    $0$ & $0$ & $0$ & $2$ & $2$ & $5$ & $-26051623$ & $-152856$ & $0$ & $3$ & $0$ & $2$ & $1$ & $0$ & $-21904078$ & $6382010$ \\
    $0$ & $0$ & $0$ & $2$ & $2$ & $20$ & $66341488$ & $16846642$ & $0$ & $3$ & $0$ & $2$ & $2$ & $0$ & $6027127$ & $6821642$ \\
    $0$ & $0$ & $0$ & $2$ & $2$ & $100$ & $33312967$ & $-14492146$ & $0$ & $3$ & $1$ & $1$ & $-1$ & $0$ & $-94832$ & $-976608$ \\
    $0$ & $0$ & $1$ & $1$ & $-1$ & $0$ & $0$ & $10729278$ & $1$ & $0$ & $0$ & $2$ & $0$ & $5$ & $-18145593$ & $2874372$ \\
    $0$ & $1$ & $0$ & $1$ & $-1$ & $0$ & $-2312669$ & $6697003$ & $1$ & $0$ & $0$ & $2$ & $0$ & $20$ & $28725120$ & $-4263374$ \\[2pt]
    $0$ & $1$ & $0$ & $1$ & $-1$ & $2$ & $-15236342$ & $-3372656$ & $1$ & $0$ & $0$ & $2$ & $0$ & $100$ & $-2722777$ & $1537328$ \\
    $0$ & $1$ & $0$ & $1$ & $-1$ & $5$ & $3943594$ & $-590898$ & $1$ & $0$ & $0$ & $2$ & $0$ & $1000$ & $-6696747$ & $-183712$ \\
    $0$ & $1$ & $0$ & $1$ & $-1$ & $20$ & $-38950094$ & $3671237$ & $1$ & $1$ & $0$ & $1$ & $-1$ & $0$ & $-9614190$ & $11841897$ \\
    $0$ & $1$ & $0$ & $1$ & $-1$ & $100$ & $-40188548$ & $-5978954$ & $1$ & $1$ & $0$ & $1$ & $-1$ & $5$ & $31018254$ & $-7230528$ \\
    $0$ & $1$ & $0$ & $1$ & $-1$ & $1000$ & $-22597287$ & $-371184$ & $1$ & $1$ & $0$ & $1$ & $-1$ & $20$ & $7221434$ & $3962349$ \\[2pt]
    $0$ & $1$ & $0$ & $2$ & $-1$ & $0$ & $2246132$ & $11634378$ & $1$ & $1$ & $0$ & $1$ & $-1$ & $100$ & $-7359774$ & $7165940$ \\
    $0$ & $1$ & $0$ & $2$ & $0$ & $0$ & $-3257822$ & $-17185047$ & $1$ & $1$ & $0$ & $1$ & $-1$ & $1000$ & $-2938617$ & $21123$ \\
    $0$ & $1$ & $0$ & $2$ & $1$ & $0$ & $42446392$ & $20055324$ & $1$ & $2$ & $0$ & $1$ & $-1$ & $0$ & $5680488$ & $-15417983$ \\
    $0$ & $1$ & $0$ & $2$ & $2$ & $0$ & $8563258$ & $-63212634$ & $1$ & $3$ & $0$ & $1$ & $-1$ & $0$ & $-1647111$ & $4456209$ \\
    \bottomrule
\end{tabular}
\caption{Coefficients for quadratic delays when $q>0$. Reading down the left half and then the right half gives the list \texttt{basis} in \texttt{quadratic\_lags.py}.}
\label{tab:quadratic:coefficients}
\end{table}

\paragraph{Lower bound for one user.}
Let $\widehat E$ denote $E$ with these additions.
We show that
\[
    \widehat E \ge \eps (W^2 + s q^2) , \qquad \eps = 10^{-6} .
\]
We subtract the right side and regard the difference as a quadratic polynomial in $W$ and $X$.
The coefficients of $W^2$ and $X^2$ are $C_0 = 1 - c \sigma^2 - \eps > 0$ and $c > 0$, respectively, and there is no mixed term.
For the terms in \cref{tab:quadratic:coefficients} that contain $W$, this holds since they have $i = 0$, $w = h = 1$, and $k = -1$.
We can therefore minimize over $W$ and $X$ by completing the square.

Suppose first that $q < 0$.
Then the terms from \cref{tab:quadratic:coefficients} vanish, and the expression before the minimization is concave in $\eta$.
Hence it suffices to consider the smallest and the largest possible values of $\eta$, i.e., $\eta = k s |q|$ with $k = 0$ and with $k = 1 / (\delta + |q|)$.
Let $\xi_0 = r + \theta - \delta$.
After the minimization and division by $s q^2$, the result is affine in $s$.
At $s = 0$ it is at least $1 - \eps - b \sigma^2 > 0$.
At $s = 1$ it equals
\begin{align*}
    & 1 - \eps + (b + e) (\xi_0^2 - \sigma^2) + 3 k^2 r^2 - k (r + \delta) / 2 \\
    &\qquad - \frac{(2 b \sigma^2 - 1 - \xi_0 / \delta + k (2 r + \theta))^2}{4 C_0}
    - \frac{(2 b \xi_0 - 1 / \delta + k)^2}{4 c} .
\end{align*}
This is a quadratic polynomial in $r$.
The program checks that its leading coefficient and its negative discriminant have positive Bernstein coefficients as polynomials in $k$ on $[0, 1 / \delta]$, so it is positive.

Suppose next that $q > 0$.
Here the program verifies a slightly stronger inequality, in which we also subtract the nonnegative term $\eps (\eta q + \eta r^2 + \eta^2 (1 + r^2 / q))$.
We clear the positive denominators and substitute $\eta = (2 / 25) t_* / (1 - t_*)$.
By $q r = \delta q - z$, the upper bound on $z$ in \eqref{eq:future:domain} is equivalent to $r \ge q - \alpha / q$.
We parametrize the possible values of the variables as follows.
\begin{itemize}
    \item For $z < 0$, let $v_0 = -z \eta / q^2$, so $0 \le v_0 \le s \le 1$ by \eqref{eq:future:domain}.
    We substitute $s = v_0 + (1 - v_0) s'$ and $r = \delta + v_0 q / \eta$, where $v_0, s' \in [0, 1]$.
    \item For $z \ge 0$ and $1 \le q \le \alpha$, we substitute $r = \delta - v_0 (\alpha / q + \delta - q)$ with $v_0 \in [0, 1]$.
    \item For $z \ge 0$ and $0 < q \le 1$, we divide the interval $q - \alpha / q \le r \le \delta$ at $r = -\delta$ and $r = 0$.
    For the last two of the three intervals, we also divide the unit square of $(q, t_*)$ along the diagonal, using the parametrizations $(x, x y)$ and $(x y, y)$ with $x, y \in [0, 1]$.
\end{itemize}
This gives seven polynomials on boxes.
The program converts each of them to the Bernstein basis, in which the monomial $x^j$ of a polynomial of degree $n$ has the coefficient $\binom{i}{j} / \binom{n}{j}$ at index $i$.
If all Bernstein coefficients are nonnegative, then the polynomial is nonnegative on the box.
Otherwise, the program bisects the box at the midpoint of one coordinate.
It works with scaled integer coefficients and rounds them down when it averages them, which preserves lower bounds.
In the program's order, the seven calculations visit $27$, $21$, $287$, $603$, $15$, $345$, and $13$ boxes, respectively, including the boxes that are divided further.
For $q = 0$, the inequality follows by continuity, with $\kappa$ and $z$ fixed.

\paragraph{Boundary terms.}
It remains to check the boundary terms for the functions $A$, for fixed $\zeta > 0$.
As $y \to 0$, the quantities $q$, $W$, and $\eta$ and their partial derivatives in $v$ and $V$ are $O(y)$.
Since $h + j + w \ge 2$ for every tuple, $A$, $A_v$, and $A_V$ are $O(y^2)$, so $F_v$ and $F_V$ are $O(y)$ for $F = U^2 u A / y$.
Moreover, $R$ and $U_{yy}$ are $O(y^{\delta - 1})$ by the estimates in the proof of \cref{lem:future:identity}.
Hence the boundary terms
\[
    y^{1 - \delta} R F_v , \qquad y^{1 - \delta} U_{yy} F_V , \qquad
    U^2 u A / y^{1 + \delta}
\]
vanish as $y \to 0$.
As $y \to \infty$, we have $q, W = O(1)$ and $\eta = O(1 / y)$, so $A$ is bounded.
Since $q_v = y / u$, $W_V = y / U$, and $\eta_v = 2 \tau q / U$, the derivatives $A_v$ and $A_V$ are $O(y)$, so $F_v$ and $F_V$ are bounded because of the factor $1 / y$ in $F$.
Since $R$ and $U_{yy}$ are $O(1 / y^2)$, the boundary terms vanish as $y \to \infty$ as well.
The same estimates apply to the functions in the identity for \eqref{eq:future:static}.

Next, consider the terms at the ends of the time interval.
Before multiplication by $y^{-\delta}$, they are at most $C M(l) / (1 + y)$ in absolute value, uniformly for $\zeta \le \xi$, where $\xi$ is the bound on the loads in \cref{app:thm:future:loads:proof}.
Indeed,
\[
    U^2 u \eta / y = \tau U v^2 , \qquad U^2 u \eta^2 / y = \tau^2 q v^3 .
\]
Only the first of these can be multiplied by $W$, and $U W = y V$.
Since $0 < q \le \alpha$ whenever these terms occur, the claim follows from the bounds on $u$, $v$, and $V$ in that proof.
If $\xi = 0$, the loads on the resource are constant.

We now multiply $\widehat E \ge \eps (W^2 + s q^2)$ by $s U^3 / y^2$, sum over the users, and integrate against $\dd \mu$.
Since the added terms contribute only $O(M(l))$, this gives the bound in the lemma.
On each finite time interval, we can let $\zeta$ tend to zero, by the bounds on the derivatives of the kernel and since the integrands in \eqref{eq:future:quadratic} and \eqref{eq:future:correction} are polynomials.
\end{proof}

\subsection{Proof of Theorem~\ref{thm:future:loads} for Cubic Delays}\label{app:future:cubic}

\begin{proof}
We now prove convergence for delays of degree at most three if $\amax \le 4 \amin$, and we prove the exponential rates in \cref{app:rates:cubic}.
We combine two inequalities.
The first one compares the best responses with an exponentially weighted average of the future actions.
The second one is the bound on the derivative of the weighted Nash gap from \cref{app:prop:loads:proof}.
We choose the weights of the two inequalities and the time scale of the average such that together they bound the integral of the squared velocities on every resource that carries load at the equilibrium.

\paragraph{The two inequalities.}
We normalize $\amax = 1$, so $1 \le \tau_i = 1 / a_i \le 4$.
We define $F_i$, $m_i$, $m_i^*$, $p$, and $P_i$ as in \cref{app:thm:future:loads:proof}.
The equilibrium exists and is unique by the same argument, since \eqref{eq:aload:C1} is positive for $g \le 2 < \gamma_n$.
Let $z_i = \dot x_i$, and fix an interval $[l, L]$.
We extend $x$ to all times by keeping it constant before $l$ and after $L$, and we let $b = x$ and $z = 0$ at these times.
Let $\lambda = 3 / 4$ and
\[
    y_i(t) = \int_0^\infty z_i(t + h) e^{-h / \lambda} \frac{\dd h}{\lambda} ,
    \qquad\text{so}\qquad \lambda \dot y_i = y_i - z_i .
\]
If we average over future times with the weights $e^{-h / \lambda} / \lambda$, then the average action is $x_i + \lambda y_i$, and the average best response is $x_i + (\lambda + \tau_i) y_i$.

We apply \cref{lem:future:ends} with $m_i - m_i^*$ in place of $m_i$ and with the private cost $P_i$.
Since $x$ is constant after $L$, we have $E(L, h) = 0$.
Since $P_i \ge 0$, the right side of \eqref{eq:future:ends} is therefore at most
\[
    P_i(x_i(l)) \int_0^h (1 - e^{-(h - s) / \tau_i}) \dd s
    = P_i(x_i(l)) \big[h - \tau_i (1 - e^{-h / \tau_i})\big] .
\]
We integrate \eqref{eq:future:ends} over $h$ with the weight $e^{-h / \lambda} / \lambda^3$ and obtain
\begin{equation}\label{eq:cubic:exp}
    \int_l^L \sum_i (m_i - m_i^*)^\top (z_i - y_i) \frac{\dd t}{\lambda}
    \le \sum_i \frac{P_i(x_i(l))}{\tau_i + \lambda} .
\end{equation}
Before $l$, we have $m_i = F_i(x(l))$ and $z_i = 0$, and $y_i$ decays exponentially as $t \to -\infty$, whereas after $L$ all velocities are zero.
If we extend the integral in \eqref{eq:cubic:exp} to all times, we therefore only add $-\sum_i (F_i(x(l)) - m_i^*)^\top y_i(l)$.
We then integrate the term that contains $F_i(x) - m_i^*$ by parts in time.
Thus
\[
    \int_\R I_0 \dd t \le \sum_i \frac{P_i(x_i(l))}{\tau_i + \lambda}
    - \sum_i (F_i(x(l)) - m_i^*)^\top y_i(l) ,
\]
where
\[
    I_0 = \sum_i \bigg[\bigg(\frac{\dd F_i(x)}{\dd t}\bigg)^{\!\top} y_i
    + \frac{(m_i - F_i(x))^\top (z_i - y_i)}{\lambda}\bigg] .
\]

The second inequality is
\[
    \int_\R B \dd t \le G_a(x(l)) ,
\]
where $G_a = \sum_i a_i g_i$ is the weighted Nash gap, including the private costs, and $B$ is the sum of the terms $B_e$ for different speeds in \cref{app:prop:loads:proof}.
To see that the calculation there extends to private costs, note that by \eqref{eq:average} and convexity, the upper right derivative of $C_i(x_i(t))$ is at most $a_i [C_i(b_i) - C_i(x_i)]$.
Thus the term $N_i$ is replaced by $-m_i^\top (b_i - x_i) - C_i(b_i) + C_i(x_i)$, which is nonnegative by the optimality of $b_i$.
Outside $[l, L]$ we have $B = 0$.

\paragraph{An inequality for one resource.}
We write each delay as a combination of $S$, $S^2 / 2$, and $S^3 / 3$ with nonnegative coefficients and include the constant terms in the private costs.
For each of these three delays, we consider the combination
\begin{equation}\label{eq:cubic:comb}
    438 I_0 + 562 B .
\end{equation}
We will add to it time derivatives of functions that vanish as $t \to \pm \infty$, which does not change its integral, and bound the result from below.

We suppress the index of the resource and write $S = \sum_i x_i$, $Z = \sum_i z_i$, and $Y = \sum_i y_i$.
Besides $x_i \ge 0$ and $x_i + \tau_i z_i \ge 0$, we have
\begin{equation}\label{eq:cubic:nonneg}
    x_i + (\tau_i + \lambda) y_i \ge 0 , \qquad
    S - x_i + Z - z_i \ge 0 .
\end{equation}
The first inequality holds since the left side is an average of future best responses.
The second one holds since $\tau_j \ge 1$ implies $x_j + z_j \ge 0$ for every $j$.
We bound the contribution of one user at a time.
For this purpose, we can add multiples of $S z_i - x_i Z$ and $S y_i - x_i Y$ to the contributions, since each of these terms sums to zero over the users.
We also distinguish whether the total load increases or decreases.

\paragraph{The delay $S^3 / 3$.}
We fix a user and write $x = x_i$, $z = z_i$, $y = y_i$, $\tau = \tau_i$, $q = \tau z$, and $r = S - x$.
We distribute the common terms in $I_0$ and $B$ as follows.
In $I_0$ we replace $S^2 Z y_i$ by $S x_i Z Y$, which does not change the sum over the users.
In $B$ we assign the part $S x_i Z^2$ of the term $S^2 Z^2$ to user $i$.
Then the contributions of the user to $I_0$ and $B$ are
\[
\begin{split}
    I_i ={}& S^2 z y + S x Z Y + 2 S x Z y \\
    & + \tfrac43 \tau \big[2 S^2 + 2 x S + (3 S + x) q + \tfrac43 q^2\big] z (z - y) , \\
    B_i ={}& z^2 \big(S^2 + S q + \tfrac13 q^2\big) + Z z (x + q) (2 S + q) + x S Z^2 .
\end{split}
\]
For nonnegative integers $j$, $k$, and $m$ with $j + k + m \le 4$, let
\[
    N_{jkm} = \frac34 \ddt \big(S^{4 - j - k - m} x^j y^k Y^m\big) ,
\]
where $\dot S = Z$, $\dot x = z$, $\dot y = \frac43 (y - z)$, and $\dot Y = \frac43 (Y - Z)$.
The term $N_{002}$ does not depend on the user's own variables.
We therefore replace it by its fraction $x / S$, which is again a polynomial, so that it occurs once in the sum over the users.
We add the terms $c_{jkm} N_{jkm}$ with $c_{jkm} = c^0_{jkm} + c^1_{jkm} (\tau - 1)$ for the following triples.
\[
\begin{array}{c|rr@{\qquad}c|rr}
    jkm & c^0_{jkm} & c^1_{jkm} & jkm & c^0_{jkm} & c^1_{jkm} \\ \hline
    002 & 237 & 0 & 120 & 65 & 1188 \\
    020 & 937 & 0 & 121 & 1439 & 627 \\
    030 & 0 & 576 & 130 & 1884 & 6949 \\
    040 & 50 & 14787 & 202 & 102 & 0 \\
    111 & 720 & 281 & 211 & 396 & -281 \\
    112 & 297 & 47 & 220 & 943 & -20
\end{array}
\]
Let $\chi = 1$ if $Z < 0$ and $\chi = 0$ if $Z \ge 0$, and let
\[
    Q = 57 S Y^2 + \chi \big[S (340 Z^2 + 15 Z Y + 360 Y^2) + 3 Z^3 - 266 Z^2 Y + 350 Z Y^2\big] .
\]
The program \texttt{cubic\_speed.py} verifies that
\begin{equation}\label{eq:cubic:pos3}
\begin{split}
    & (S + Z) \Big[438 I_i + 562 B_i + \sum c_{jkm} N_{jkm} - z^4 - S r z^2 - S x (z + Z)^2\Big] \\
    &\qquad + (S z - x Z) Q + 355 \chi (S + Z) (S y - x Y) Z^2 \ge 0
\end{split}
\end{equation}
whenever \eqref{eq:cubic:nonneg} holds, $x, r \ge 0$, $x + \tau z \ge 0$, and $1 \le \tau \le 4$, for every $Y \in \R$.

We sum \eqref{eq:cubic:pos3} over the users, so the two terms in the second line vanish.
If $S + Z > 0$, we divide by $S + Z$ and find that \eqref{eq:cubic:comb} with the added derivatives is at least
\[
    \sum_i \big[z_i^4 + S (S - x_i) z_i^2 + S x_i (z_i + Z)^2\big] .
\]
This also holds if $S + Z = 0$.
Indeed, if we increase every $x_i$ by a small constant and keep all velocities, then all constraints still hold and $S + Z$ becomes positive, and both sides are polynomials.

For a given number of users, the last two terms in this sum contribute at least $c S^2 \sum_i z_i^2$ for some $c > 0$.
By homogeneity and compactness, it suffices to show that they do not both vanish if $S = 1$ and $z \ne 0$.
If they vanish, then $z_i = 0$ for every user with $x_i < 1$.
If there is a user with $x_i = 1$, then $z_i = Z$, and $z_i + Z = 0$ gives $z_i = 0$ as well.

\paragraph{The delays $S^2 / 2$ and $S$.}
For the delay $S^2 / 2$, we first add to $I_0$ the time derivative of
\[
    \frac{3 S}{8} \Big(Y^2 + \sum_i y_i^2\Big)
    + \sum_i \tau_i \big[(S + \tfrac12 x_i) y_i^2 + \tfrac12 \tau_i y_i^3\big] .
\]
The result is $(S + 3 Z / 8) Y^2 + \sum_i I_i$, where in the notation above
\[
    I_i = \big(S + \tfrac38 Z + \tau Z + \tfrac12 q\big) y^2 + Z x y
    + \tfrac43 \tau \big[2 S + x + \tfrac32 \tau (z + y)\big] (z - y)^2 .
\]
To see this, note that $m_i - F_i(x) = \tau z (2 S + x + 3 \tau z / 2)$ on this resource.
In the term with the factor $z - y$, the derivative of the last sum subtracts from this expression the same expression with $y$ in place of $z$.
The contribution of the user to $B$ is
\[
    B_i = \big(S + \tfrac12 q\big) z^2 + Z z (x + q) + x Z^2 .
\]
Under the same constraints as above, the program verifies that
\begin{equation}\label{eq:cubic:pos2}
    (S + Z) [438 I_i + 562 B_i - S z^2] + 438 (S z - x Z) Z^2 \ge 0 .
\end{equation}
We sum over the users as before.
Since $S + 3 Z / 8 \ge 0$, we obtain the lower bound $S \sum_i z_i^2$.

For the delay $S$, we add to $I_0$ the time derivative of $\frac38 (Y^2 + \sum_i (1 + 8 \tau_i / 3) y_i^2)$.
The result is
\[
    Y^2 + \sum_i \big[y_i^2 + \tfrac83 \tau_i (z_i - y_i)^2\big] \ge 0 ,
\]
and $B = Z^2 + \sum_i z_i^2$.

\paragraph{Convergence.}
Let $\ell_e$ again denote the full delay function on resource $e$.
We add the lower bounds for the three delays, weighted by their coefficients in $\ell_e$, over all resources, and integrate over time.
With the upper bounds on the integrals of $I_0$ and $B$, this gives
\begin{equation}\label{eq:cubic:used}
    \int_l^L \sum_e \ell_e'(S_e) \sum_i \dot x_{ie}^2 \dd t
    \le C \bigg(G_a(x(l)) + \sum_i P_i(x_i(l))
    + \sum_i \big|(F_i(x(l)) - m_i^*)^\top y_i(l)\big|\bigg)
\end{equation}
for a constant $C$ that does not depend on the interval.
The right side is bounded, so the integral over all $t \ge 0$ is finite.
The integrand is uniformly continuous in time, since the best responses are continuous on the compact set of profiles and the velocities are bounded.
Hence it tends to zero.

Consider a limit point of the trajectory.
On every resource with a positive load at this point, all velocities are zero there.
Suppose that a user has a nonzero velocity on a resource with zero load, which must then be positive.
By continuity, whenever the trajectory comes close to the limit point, this velocity stays above a positive constant for some fixed time.
During this time the load on the resource grows to a positive level, so the integrand does not tend to zero, which is a contradiction.
Thus every limit point is an equilibrium, and the trajectory converges to the unique equilibrium.

\paragraph{Verification of \eqref{eq:cubic:pos3} and \eqref{eq:cubic:pos2}.}
The program \texttt{cubic\_speed.py} uses exact arithmetic and only Python's standard library.
It multiplies the left side of \eqref{eq:cubic:pos3} by $36$, writes the result as $A Y^2 + A' Y + A''$, and checks that $A$, $A''$, and $4 A A'' - (A')^2$ are nonnegative.
It also checks the left side of \eqref{eq:cubic:pos2}, multiplied by $24$.
These four polynomials are homogeneous in $x$, $r$, $z$, $y$, and $Z$, with degrees $3$, $5$, $8$, and $4$, respectively.
In the program, the derivatives $N_{jkm}$ are multiplied by four.

We first describe how $34$ substitutions remove the constraints.
Let $w = Z - z$, and let $z = 4 e v$ and $y = 4 f u$ with $u, v \ge 0$ and signs $e, f \in \{-1, 1\}$.
The constraints on $x$ and $r$ are
\[
    x \ge \max\{0, -\tau z, -(\tau + \tfrac34) y\} , \qquad r \ge \max\{0, -w\} .
\]
We therefore write $x$ and $r$ as these maxima plus free variables $\hat x \ge 0$ and $\hat r \ge 0$, and divide the domain into cones on which the maxima are linear.
For $u$ and $v$ we use the following cones, where $\hat a, \hat b \ge 0$.
If $e = f = -1$, let $\Lambda = 4 \tau + 3$.
We use
\[
    (v, u) = (\Lambda (\hat a + \hat b), 4 \tau \hat b) , \quad
    (v, u) = (\Lambda (\hat a + \hat b), 4 \tau \hat a + \Lambda \hat b) , \quad
    (v, u) = (\hat a, \hat a + \hat b) ,
\]
which are separated by the ratios $u / v = 4 \tau / (4 \tau + 3)$ and $u / v = 1$.
If $e = f = 1$, we use $(v, u) = (\hat a + \hat b, \hat b)$ and $(v, u) = (\hat a, \hat a + \hat b)$, and if $e \ne f$, we use $(v, u) = (\hat a, \hat b)$.

Next, we divide the range of $w$, with a free variable $\hat c \ge 0$.
If $e w \ge 0$, we write $w = 4 e \hat c$, and if $e w \le -8 v$, we write $w = -4 e (2 v + \hat c)$.
Otherwise, we write $w = -4 e (\epsilon v + d)$ with $\epsilon \in \{0, 1\}$ and $0 \le d \le v$.
To express $d \le v$ in terms of free variables, suppose first that $v = \Lambda (\hat a + \hat b)$, where we let $\Lambda = 1$ in the cone $(\hat a + \hat b, \hat b)$.
If $d \le \Lambda \hat b$, we write $d = \Lambda \hat c$ and replace $\hat b$ by $\hat b + \hat c$.
If $d \ge \Lambda \hat b$, we write $d = \Lambda (\hat b + \hat c)$ and replace $\hat a$ by $\hat a + \hat c$.
If $v = \hat a$, we write $d = \hat c$ and replace $\hat a$ by $\hat a + \hat c$.
Thus there are six choices for $w$ in each of the three cones with $v = \Lambda (\hat a + \hat b)$ and four choices in each of the other four cones, which gives $34$ substitutions.
In each of them, $Z = z + w$ does not change its sign, and the program uses the corresponding value of $\chi$, also at $Z = 0$.

After such a substitution, we have to show that a polynomial is nonnegative for all $\tau \in [1, 4]$ and all nonnegative values of $\hat x$, $\hat r$, $\hat a$, $\hat b$, and $\hat c$.
Let $m$ be its degree in $\tau$.
We substitute $\tau = (\mu + 4 \nu) / (\mu + \nu)$ with $\mu, \nu \ge 0$, multiply by $(\mu + \nu)^m$, and check whether the coefficient of each $\mu^{m - j} \nu^j$ is a nonnegative polynomial in the other five variables.
If this fails, we repeat the check after each of the substitutions $(\mu, \nu) = (2 \mu' + \nu', \nu')$ and $(\mu, \nu) = (\nu', 2 \mu' + \nu')$, which cover the cases $\mu \ge \nu$ and $\mu \le \nu$.
Under the first one, the new coefficient with index $j$ is the sum of the old coefficients with indices $i \le j$, weighted by $2^{m - j} \binom{m - i}{j - i}$.
For the second one, we first reverse the order of the old coefficients.

To show that such a coefficient is nonnegative on the orthant, it suffices that all its monomials have nonnegative coefficients.
Otherwise, the program chooses two of the five variables, which we call $h$ and $k$ here, and integers $j, j' \ge 0$, and uses the two substitutions
\[
    (h, k) = (h' + 2^j k', 2^{j'} k') \quad\text{and}\quad (h, k) = (2^j h', k' + 2^{j'} h') .
\]
They cover the orthant by two cones, which are separated by the ratio $h / k = 2^{j - j'}$.
The new coefficients follow from the binomial theorem.
The rule for choosing the variables and the powers of two affects only the running time.
The four checks succeed after $152$, $1{,}698$, $4{,}811$, and $252$ such polynomials, respectively, including those for which the orthant is divided further.
\end{proof}

\subsection{Proof of Theorem~\ref{thm:affine}}\label{app:affine}

\begin{proof}
Let $k = \lfloor n / 2 \rfloor$ and $l = n - k$, so $k l = \lfloor n^2 / 4 \rfloor$, and let $R_n > 1$ be the solution of $k l (R_n + R_n^{-1} - 2) = 4 (n + 1)$.
Then \eqref{eq:affine:cut} is equivalent to $R \le R_n$.
We first bound the quadratic form of the game and prove convergence for $R \le R_n$, and we then prove that the edge loads at equilibrium are unique on networks.
For $R > R_n$, \cref{thm:cycle:affine} gives a counterexample on a network as described in the theorem.

\paragraph{The smallest eigenvalue.}
Let $J$ be the derivative of the vector of all users' marginal costs without the costs $\psi_i$.
Consider one resource and omit its index, and let $P = \sum_i \beta_i$ and $Q = \sum_i 1 / \beta_i$.
In the coordinates $\sqrt{\beta_i} z_i$ from \cref{sec:gap:affine}, the quadratic form of $J$ on this resource has the matrix $I + (u v^\top + v u^\top) / 2$, where $u_i = \sqrt{\beta_i}$ and $v_i = 1 / \sqrt{\beta_i}$.
Since $u^\top v = n$, $\|u\|^2 = P$, and $\|v\|^2 = Q$, its smallest eigenvalue is $1 + (n - \sqrt{P Q}) / 2$.
Unless $u$ and $v$ are parallel, the corresponding eigenvectors are the multiples of $u / \|u\| - v / \|v\|$.

We can scale the slopes such that they lie in $[1, R]$.
The product $P Q$ is strictly convex in each slope when the others are fixed, so it attains its maximum only if every slope is $1$ or $R$.
If $j$ slopes are $R$ and the others are $1$, then $P Q = n^2 + j (n - j) (R + R^{-1} - 2)$, which is largest for $j = k$.
Hence
\begin{equation}\label{eq:affine:factor}
    z^\top J z \ge \lambda z^\top D z , \qquad
    \lambda = \frac{n + 2 - \sqrt{n^2 + k l (R + R^{-1} - 2)}}{4} ,
\end{equation}
where $D$ is the block diagonal matrix with the blocks $D_i = 2 \diag(\beta_{ie})$.
If $R \le R_n$, then $\lambda \ge 0$.
If $R < R_n$, then $\lambda > 0$, so the game is strongly monotone and the equilibrium is unique.

\paragraph{Convergence.}
Let $R \le R_n$.
The null space of the symmetric part of $J$ is the direct sum of subspaces of dimension at most one, one for each resource.
The skew-symmetric part of $J$ has no terms between different resources, and as a bilinear form it vanishes on each line.
Hence it vanishes on the whole null space.
If we restrict $J$ to the directions in the affine hulls of the action sets, the null space can only become smaller, since the symmetric part is positive semidefinite.
Thus the last condition in \cref{prop:subspaces} holds.
The interactions are bilinear, and each user's own cost is the sum of a positive definite quadratic function and a convex function.
Therefore every trajectory converges to a single equilibrium by \cref{thm:spectrum}.
This argument only uses $P Q \le (n + 2)^2$ on each resource.

For polytopes and polyhedral private costs, \cref{cor:pa} gives both exponential rates.
For $R < R_n$, we give explicit rates for all action sets and private costs of the theorem in \cref{app:rates:affine}.

\paragraph{Uniqueness on networks.}
Suppose that $\psi_i = 0$ and that each action set is given by linear equalities $A x_i = r_i$, with the same matrix $A$ for all users, and by an interval for each load.
By flow conservation, this includes the networks in the theorem.
Suppose that two equilibria differ by $z$.
Adding their optimality conditions gives $z^\top J z \le 0$, so $z^\top J z = 0$.
Moreover, all profiles on the segment between them are equilibria.
Indeed, let $w$ be a feasible profile, and consider the inner product of the marginal costs at a point of the segment with the difference between $w$ and this point.
Since the marginal costs are affine and $z^\top J z = 0$, this inner product is affine along the segment.
It is nonnegative at both ends, so it is nonnegative on the whole segment.

Consider a resource on which some load changes along the segment.
Then $P Q = (n + 2)^2$ on this resource, so every slope has one of the two extreme values, and the changes $z_i$ are proportional to
\begin{equation}\label{eq:affine:dir}
    c_i = \frac{1}{\sqrt P} - \frac{1}{\beta_i \sqrt Q} .
\end{equation}
Since $\sqrt{P / Q}$ lies strictly between the two extreme values, all $c_i$ are nonzero.
Hence at every interior point of the segment, the load of every user on every such resource lies in the interior of its interval.
Let $T = \sum_i z_i$.
Since $A T = 0$, each user can change her loads at these points in the directions $T$ and $-T$, so the inner product of her marginal costs with $T$ is zero.
Subtracting this equality at two such points gives $\langle (J z)_i, T \rangle = 0$ for every user $i$.

On the other hand, $\sum_i c_i = -2 / \sqrt P$ and $\sum_i \beta_i c_i = 2 / \sqrt Q$, since $\sqrt{P Q} = n + 2$.
Hence on each resource $e$ on which some load changes,
\[
    \sum_i (J z)_{ie} = \sum_i \beta_{ie} z_{ie} + P_e T_e
    = \frac{n + 1}{n + 2} P_e T_e .
\]
We multiply by $T_e$ and sum over the resources.
By the equalities above, the left side becomes zero, so $T = 0$.
Since $\sum_i c_i \ne 0$, it follows that $z = 0$.
\end{proof}

\section{Contraction under Budget Constraints}\label{app:budget}

\subsection{Proof of Theorem~\ref{thm:route}}\label{app:thm:route:proof}
\begin{proof}
We first show that the equilibrium is unique.
We then bound the change in a best response and use this bound in each of the three cases.

\paragraph{Existence and uniqueness.}
Each user's cost is continuous and strictly convex in her own loads, so her best response is unique and continuous, and an equilibrium exists by Brouwer's fixed point theorem.
Let $\lambda_i$ be the Lagrange multiplier of user $i$'s demand constraint at an equilibrium.
On a link $e$ with positive total load $S_e$, the optimality conditions give
\[
    x_{ie} = \frac{(\lambda_i - \ell_{ie}(S_e))_+}{\ell'_{ie}(S_e)} ,
\]
and on a link with zero total load, $\lambda_i \le \ell_{ie}(0)$ for every user.
Consider a second equilibrium, whose loads and multipliers we denote with primes, and let $A$ be the set of links with $S_e > S'_e$.
If $\lambda_i \le \lambda'_i$, the displayed formula shows that $x_{ie} \le x'_{ie}$ on every link in $A$, since $\ell_{ie}$ is increasing and $\ell'_{ie}$ is nondecreasing.
Otherwise, the same formula shows that $x_{ie} \ge x'_{ie}$ on every link outside $A$, and since both assignments meet the same demand, user $i$'s total load on $A$ is again at most that in the second equilibrium.
Summing over the users shows that the total load on $A$ is at most that in the second equilibrium, which contradicts the definition of $A$ unless $A$ is empty.
By symmetry, the total loads in the two equilibria agree.
They determine each multiplier through the demand constraint, and hence all loads.

\paragraph{The optimal load on one link.}
Let $d = \sum_i d_i$ be the total demand.
Let $s_i$ be the vector of the total loads of all users except $i$, let $s_i^*$ be this vector at the equilibrium, and let $\lambda_i^*$ be user $i$'s multiplier at the equilibrium.
For a link $e$ and $0 \le s \le d - d_i$, consider the minimizer $b$ of
\[
    b \, \ell_{ie}(s + b) - \lambda_i^* b \qquad\text{over}\qquad 0 \le b \le d_i .
\]
It is continuous and nonincreasing in $s$.
If $\lambda_i^* \le \ell_{ie}(0)$, it is zero for all $s$.
Otherwise it is positive at $s = 0$, so $s + b$ is bounded away from zero by compactness.
Hence the bound on the derivative in \cref{sec:budget:route} holds for some $K < 1$ wherever $0 < b < d_i$.
These values of $s$ form an interval, and the minimizer is constant on either side of it.
Therefore, if $s$ changes by $\Delta$, the minimizer changes by $-k \Delta$ for some $k \in [0, K]$.
Since there are finitely many users and links, we can take the same $K$ with $1 / 2 \le K < 1$ for all of them.
If the bound $E$ holds, we can take $K = (1 + E) / (2 + E)$, since the constraint $b \le d_i$ ensures that all loads in this argument are feasible.

\paragraph{The change in a best response.}
We now give a formula for the change in the best response, which we also use for \cref{thm:route:many}.
Let $\Delta s = s_i - s_i^*$.
At the multiplier $\lambda_i^*$, the optimal load on link $e$ changes by $-k_{ie} \Delta s_e$ for some $k_{ie} \in [0, K]$.
Let $D = \diag(k_{i1}, \ldots, k_{im})$.
In general, the vector $x_i^* - D \Delta s$ does not meet the demand constraint, so we have to adjust the multiplier.
The optimal load on each link is nondecreasing in the multiplier.
Hence the adjustments on the links are either all nonnegative or all nonpositive, and they sum to $\one^\top D \Delta s$, the amount that is needed to meet the demand.
Therefore there is a probability vector $\pi$ over the links such that
\begin{equation}\label{eq:route:move}
    b_i(s_i) - x_i^* = -D \Delta s + \pi (\one^\top D \Delta s) .
\end{equation}
If $\one^\top D \Delta s = 0$, all adjustments are zero and we can choose any $\pi$.
The formula also covers links on which the optimal load becomes zero or reaches $d_i$.

Let $P$ be the sum of the positive entries of $D \Delta s$, and let $N$ be the sum of the absolute values of its negative entries.
Then
\[
    \|b_i(s_i) - x_i^*\|_1 \le P + N + |P - N| = 2 \max\{P, N\} \le K \|\Delta s\|_1 .
\]
For the last inequality, note that the entries of $\Delta s$ sum to zero, so its positive entries and its negative entries each sum to $\|\Delta s\|_1 / 2$ in absolute value.

If $E$ is finite, the same $K$ works for every multiplier.
In this case, \eqref{eq:route:move} and the bound on the norm also hold for the difference between user $i$'s best responses to any two vectors of the other users' loads with the same sum.

\paragraph{Two users.}
Let $\delta_i = \|x_i - x_i^*\|_1$ be the distance of user $i$'s loads from her equilibrium loads, and let $j$ be the other user.
By \eqref{eq:br} and the triangle inequality, the upper right derivative of $\delta_i$ is at most $a_i (K \delta_j - \delta_i)$.
Hence the upper right derivative of $\max\{\delta_1, \delta_2\}$ is at most $-\amin (1 - K)$ times this maximum.

\paragraph{Two links.}
On two links, we have $\Delta s_2 = -\Delta s_1$, so by \eqref{eq:route:move} the optimal load on the first link changes by $-(\pi_2 k_{i1} + \pi_1 k_{i2}) \Delta s_1$.
Thus the equation for $z_i$ in \cref{sec:budget:route} holds with $k_i = \pi_2 k_{i1} + \pi_1 k_{i2} \in [0, K]$.
Suppose that $Z \ge 0$.
By this equation, each positive $z_i$ decreases at a rate of at least $\amin (1 - K) z_i$, and if $z_i = 0$, then $\dot z_i \le 0$.
Hence the upper right derivative of $\sum_i [z_i]_+$ is at most $-\amin (1 - K)$ times this sum.
Similarly, if $Z \le 0$, the same bound holds for $\sum_i [-z_i]_+$.
Since $L$ equals the first sum if $Z \ge 0$ and the second sum if $Z \le 0$, it decays with exponent $\amin (1 - K)$.

\paragraph{Links that differ only in their capacities.}
Suppose that $\ell_{ie}(S) = \ell_i(S / q_e)$.
Let $Q = \sum_e q_e$.
We divide the capacities by $Q$ and replace $\ell_i(u)$ by $\ell_i(u / Q)$, which does not change the delays, so we can assume that the capacities sum to one.
We measure all loads per unit of capacity.
Consider user $i$'s best response and its multiplier $\lambda_i$.
On link $e$, let $\sigma = s_{ie} / q_e$ be the load of the other users and $y = b_{ie} / q_e$ her optimal load, both per unit of capacity.
Then $y = 0$ if $\ell_i(\sigma) \ge \lambda_i$, and $\ell_i(\sigma + y) + y \ell_i'(\sigma + y) = \lambda_i$ otherwise.
Thus for a given multiplier, $y$ is the same function of $\sigma$ on every link.

We bound the slope of this function.
The average of the optimal loads $y$ with weights $q_e$ is $d_i$, so $y \ge d_i$ on some link, and hence $\lambda_i \ge \ell_i(d_i) > \ell_i(0)$.
Wherever $y > 0$, the total $S = \sigma + y$ satisfies
\[
    \ell_i(S) + S \ell_i'(S) \ge \lambda_i \ge \ell_i(d_i) ,
\]
so it is bounded away from zero, uniformly in the multiplier.
Moreover, $S$ is nondecreasing in $\sigma$, so if we compare the values of $\sigma$ on two links, $S$ is at most $d / \min_e q_e$ between them.
On this range, the slope of $y$ as a function of $\sigma$ lies in $[-K, 0]$ after increasing $K < 1$ if necessary.
If the bound $E$ holds, then $K = (1 + E) / (2 + E)$ still works, since every total in this range is feasible on a link of smallest capacity.

The loads $x_{ie} = q_e d_i$ satisfy all optimality conditions, so they form the unique equilibrium.
For two links $e$ and $f$, let $z_i = x_{ie} / q_e - x_{if} / q_f$ and $Z = \sum_i z_i$.
By the bound on the slope, these differences satisfy the equation for $z_i$ in \cref{sec:budget:route} with some $k_i \in [0, K]$.
As in the case of two links, the quantity $L$ formed from these $z_i$ decays with exponent $\amin (1 - K)$.
Finally, $x_{ie} / q_e - d_i = \sum_f q_f (x_{ie} / q_e - x_{if} / q_f)$, so the values of $L$ for all pairs of links bound the distance of every load from its equilibrium value.

\paragraph{The distance to the equilibrium and the Nash gap.}
Let $D$ be $\max\{\delta_1, \delta_2\}$ in the first case, $L$ in the second case, and the largest value of $L$ over all pairs of links in the third case.
In each case, $D$ is a norm of the difference between the profile and the equilibrium on the subspace of differences that preserve all demands, and
\[
    D(t) \le D(0) e^{-\amin (1 - K) t} \qquad (t \ge 0) .
\]
Since all norms on this subspace are equivalent, the Euclidean distance to the equilibrium decays with the same exponent.

For the Nash gap, we use \cref{lem:rates:gains}.
Our comparison at the equilibrium multiplier bounds the distance between a best response and the equilibrium by a constant times $\|x - x^*\|$.
The marginal costs have such a bound as well.
On a link with a positive load at the equilibrium, they are continuously differentiable near the equilibrium.
On a link with zero load, the marginal cost of user $i$ differs from its equilibrium value by
\[
    \ell_{ie}(S) - \ell_{ie}(0) + x_{ie} \ell_{ie}'(S) = O(S) ,
\]
since $0 \le x_{ie} \le S$ and $\ell_{ie}'$ is bounded.
Since $2 (1 - K) \le 1$, the lemma shows that the Nash gap is $O(e^{-2 \amin (1 - K) t})$.
\end{proof}

\subsection{Proof of Theorem~\ref{thm:route:many}}\label{app:route:many}

\begin{proof}
We compare two trajectories.
Let $z_i$ be the difference between the load vectors of user $i$, let $Z = \sum_i z_i$, and let $s_i = Z - z_i$ be the difference between the total loads of the other users.
Let $b_i$ be the difference between the two best responses of user $i$, so $\dot z_i = a_i (b_i - z_i)$.
The coordinates of $s_i$ and those of $b_i$ sum to zero.

\paragraph{Decomposing the change in a best response.}
By \eqref{eq:route:move}, for each user there are a probability vector $\pi_i$ over the links and numbers $k_{ie}$ such that
\[
    b_i = -B_i s_i , \qquad
    B_i = (I - \pi_i \one^\top) \diag(k_{ie}) , \qquad 0 \le k_{ie} \le K , \qquad K = \frac{1 + E}{2 + E} .
\]
We write $B_i / K$ as an average of simpler matrices.
Suppress the index of the user.
We draw a link $h$ with probabilities $\pi_e$.
Independently, we include each link $e$ in a set $U$ with probability $k_e / K$, and we then remove $h$ from $U$.
Let $e_h$ be the $h$th unit vector.
Then $B / K$ is the expectation of the matrices
\[
    A_{U,h} = (I - e_h \one^\top) \diag(\one_U) , \qquad h \notin U .
\]
We can remove $h$ from $U$ since $(I - e_h \one^\top) e_h = 0$.
The matrix $A_{U,h}$ keeps the changes on the links in $U$, assigns the negative of their sum to link $h$, and sets all other changes to zero.
It is a projection, i.e., $A_{U,h}^2 = A_{U,h}$.

\paragraph{Equal speeds.}
We first bound the norms of these projections on the subspace of vectors $s$ with $\one^\top s = 0$.
Let $j = |U| > 0$.
The squared norm of $A_{U,h} s$ is $\sum_{e \in U} s_e^2 + (\sum_{e \in U} s_e)^2$.
Given the entries of $s$ in $U$, its squared norm is smallest if the other entries are equal, and it is then $\sum_{e \in U} s_e^2 + (\sum_{e \in U} s_e)^2 / (m - j)$.
The ratio of the two expressions is largest if the entries in $U$ are equal, and it is then $(1 + j) (m - j) / m$.
Hence all projections $A_{U,h}$ have norm at most $c = \sqrt{\lfloor (m + 1)^2 / 4 \rfloor / m}$.

Next, we bound the norm of $B - \delta I$ for a number $\delta$.
With respect to its range and the orthogonal complement of its range, a projection has the block form $\left(\begin{smallmatrix} I & M \\ 0 & 0 \end{smallmatrix}\right)$, where $\|M\| \le \sqrt{c^2 - 1}$ if its norm is at most $c$.
Hence $\|K A_{U,h} - \delta I\|$ is at most the largest singular value of the upper triangular two-by-two matrix with diagonal entries $|K - \delta|$ and $|\delta|$ and the entry $K \sqrt{c^2 - 1}$ above the diagonal.
Since $B$ is an average of the matrices $K A_{U,h}$ and the norm is convex,
\[
    \|B - \delta I\| \le R = \tfrac12 \left(K c
    + \sqrt{(K - 2 \delta)^2 + K^2 (c^2 - 1)}\right) .
\]

Let the speeds be one, and let
\[
    \gamma = \frac{n - 2}{n} , \qquad \delta = \frac{\gamma}{1 + \gamma} , \qquad
    2 V = \sum_i \|z_i\|^2 + \gamma \|Z\|^2 , \qquad y_i = z_i + \gamma Z .
\]
Since $\dot z_i = b_i - z_i = -(z_i + B_i s_i)$ and $z_i = (1 - \delta) y_i - \delta s_i$, we have
\[
    -\dot V = \sum_i y_i^\top (z_i + B_i s_i)
    = \sum_i y_i^\top \big[(1 - \delta) y_i + (B_i - \delta I) s_i\big] .
\]
We chose $\gamma$ such that
\[
    \sum_i \|y_i\|^2 = \sum_i \|s_i\|^2
    = \sum_i \|z_i\|^2 + (n - 2) \|Z\|^2 \ge 2 V .
\]
By the Cauchy--Schwarz inequality, $-\dot V \ge 2 (1 - \delta - R) V$.
It remains to check that $R < 1 - \delta$.
The condition in part~(i) is equivalent to $K (c - 1) < (1 - K) (1 - \gamma)$.
It implies $K c < 1 \le 2 (1 - \delta)$.
Squaring then shows that $R < 1 - \delta$ is equivalent to the same condition.
Thus for a common speed $a$, the distance between the two trajectories decays with exponent $a (1 - \delta - R)$.
We apply this with the equilibrium as the second trajectory.

\paragraph{Three users on three links.}
Now let the speeds be arbitrary, let $m = n = 3$, and let $2 V = \sum_i \|z_i\|^2 / a_i$.
Since $E \le 3$, we have $K \le 4 / 5$, so $0 \le k_{ie} \le 4 / 5$ and the decomposition above also holds with $4 / 5$ in place of $K$.
Since $-\dot V = \sum_i z_i^\top (z_i + B_i s_i)$ is linear in the matrices $B_i$, it suffices to bound it from below if each $B_i$ is $4 / 5$ times one of the projections.

To eliminate the constraint that the entries of $z_i$ sum to zero, let
\[
    \Theta = \begin{pmatrix} 1 & 0 \\ 0 & 1 \\ -1 & -1 \end{pmatrix} , \qquad
    \Gamma = \Theta^\top \Theta , \qquad z_i = \Theta u_i .
\]
Let $\theta_j$ be the $j$th row of $\Theta$.
For a projection $A$, there are eight possibilities for $M = \Theta^\top A \Theta$, namely $0$, $\Gamma$, and $(\theta_j - \theta_h)^\top \theta_j$ for $j \ne h$.
Given one projection for each user, $-10 \dot V$ is a quadratic form in $(u_1, u_2, u_3)$.
Its symmetric matrix has the diagonal blocks $10 \Gamma$ and the off-diagonal blocks $4 (M_i + M_j^\top)$.
Up to permutations of the users, there are $120$ choices of the three projections.
We compute the six leading principal minors for all of them.
Their minima are
\[
    20 , \quad 300 , \quad 1840 , \quad 11664 , \quad 27456 , \quad 34496 .
\]
All six minors remain positive if we replace the diagonal blocks by $(10 - 1 / 50) \Gamma$.
The program \texttt{routing\_contraction.py} checks this for the same choices.
By Sylvester's criterion, $-\dot V \ge \sum_i \|z_i\|^2 / 500$, so the distance to the equilibrium decays with exponent $\amin / 500$.

\paragraph{The Nash gap.}
In both parts, the exponent $\mu$ of the distance is at most $\amin / 2$.
In part~(i), this holds since $R \ge K - \delta$ and $K \ge 1 / 2$.
As in the proof of \cref{thm:route}, the Nash gap therefore decays with exponent $2 \mu$ by \cref{lem:rates:gains}.
\end{proof}

\subsection{Proof of Theorem~\ref{thm:quartic}}\label{app:quartic}

\begin{proof}
In both cases, we prove that every trajectory converges to the unique equilibrium.
\Cref{app:rates:links} proves the exponential bounds for equal demands and the local result for $r = 4$ with arbitrary demands and speeds.
The equilibrium is unique by the argument at the beginning of \cref{app:thm:route:proof}.
Since $S \ell_e''(S) / \ell_e'(S) = r - 1$ for $S > 0$, the best responses are Lipschitz continuous by the bound after \eqref{eq:route:move}.

\paragraph{Equal demands: bounds on the loads.}
Let $D$ be the total demand, let $\ell_e(S) = c_e + d_e S^r$ with $1 \le r \le 9$, and let $\lambda_i(x)$ be the multiplier of user $i$'s demand constraint at her best response to $x_{-i}$.
This multiplier is continuous in $x$, since some coordinate of each best response is positive.
Let $\Omega$ be the limit set of a trajectory, let $M$ be the largest value of these multipliers over all users and all profiles in $\Omega$, and let
\[
    R_e = \left(\frac{(M - c_e)_+}{d_e}\right)^{1 / r} .
\]
We claim that $S_e \le R_e$ on $\Omega$ for every link.
Consider a complete trajectory in $\Omega$ through a point at which $S_e$ attains its maximum over $\Omega$, and suppose that this maximum is positive and at least $R_e$.
Then $\ell_e(S_e) \ge M$ at this point.
Every user who sends traffic over the link has a marginal cost strictly above $M$, so she reduces her traffic, and no other user starts to use the link.
Thus $S_e$ strictly decreases at its maximum, which is a contradiction.
In particular, no user sends traffic over links with $R_e = 0$, and we omit these links.

The sum of the bounds $R_e$ is not much larger than $D$.
Consider a profile in $\Omega$ and a user at which $M$ is attained, let $b_e$ be her optimal load on link $e$, and let $T_e = S_e + b_e - x_{ie}$.
Then
\[
    R_e = T_e (1 + r b_e / T_e)^{1 / r} .
\]
If $b_e > 0$, this holds since her marginal cost on the link is $M$.
If $b_e = 0$, then $T_e \le S_e \le R_e$, and $\ell_e(T_e) \ge M$ by optimality, so $T_e = R_e$.
Since $\sum_e T_e = D$ and $\sum_e b_e = D / n$, Jensen's inequality gives
\[
    R := \sum_e R_e \le D (1 + r / n)^{1 / r} .
\]

\paragraph{Equal demands: a decreasing function.}
We consider one link and divide all loads on it by $R_e$.
Let $S \le 1$ be the resulting total load.
For $0 \le s \le 1$, let $f(s) \ge 0$ be the solution of
\[
    (s + f)^r + r f (s + f)^{r - 1} = 1 .
\]
Since every multiplier is at most $M$, the optimal load of user $i$ on this link is at most $f(S - x_i)$.
Let $T = s + f$, $y = f / T$, $A = 1 + (r - 1) y$, and $B = A + 1$.
Differentiation gives
\[
    -f' = \frac AB , \qquad f'' = \frac{(r - 1) (1 + r y)}{T B^3} .
\]
We need two consequences.
First, let $s = S - x$ with $0 \le x \le S \le 1$.
Since $1 = T (1 + r y)^{1 / r} \le T (1 + y)$, we have $x \le 1 - s \le 2 y T$, and it follows that
\[
    \frac{\dd^2}{\dd x^2} \big\{x [f(S - x) - x]\big\}
    \le -\frac{2 [4 + 3 (r - 1) y - (r - 1) y^2]}{B^3} < 0 .
\]
Second, $s f'' \le (r - 1) A / B^3 \le 2 A / B$ for $r \le 9$.
Therefore the function
\[
    H(S) = S \big[f\big((1 - \tfrac1n) S\big) - \tfrac1n S\big]
\]
satisfies $H'' \le -2 / n$.
It vanishes at $S = 0$ and at $S = (1 + r / n)^{-1 / r}$, so it is negative above the latter value.

We return to the original units.
Applying Jensen's inequality first to the users and then to the links, we obtain on $\Omega$
\[
    \ddt \sum_{i, e} \frac{x_{ie}^2}{2 a_i R_e}
    \le \sum_e R_e H(S_e / R_e)
    \le R H(D / R) \le 0 .
\]
If the derivative is zero, then all users send the same traffic over each link, the ratios $S_e / R_e$ are equal for all links, and $D / R = (1 + r / n)^{-1 / r}$.
These loads are the equilibrium loads.
Indeed, the marginal cost of every user is $M$ on each link that we kept, and the delay of each omitted link is at least $M$ at zero load.

Consider a complete trajectory in $\Omega$ through a point at which the sum above attains its minimum over $\Omega$.
Since the sum cannot decrease further, this point is the equilibrium.
Similarly, a point at which the sum attains its maximum is the equilibrium, since the sum cannot have been larger earlier.
Thus the sum is constant on $\Omega$, so every point of $\Omega$ is the equilibrium.

\paragraph{Different demands: an inequality on one link.}
Now let $r = 4$ and $a = \amin \le a_i \le 5 a / 2$.
Let $\beta = 2 / a$, $\alpha_i = \beta a_i$, $\chi_i = (4 + \alpha_i) / 3$, and $\gamma = 98 / 100$, so $2 \le \alpha_i \le 5$ and $2 \le \chi_i \le 3$.
On each link, let $S$ and $P$ be the current and the equilibrium total load, let $\ell$ be the delay function, and let $g = \ell'$.
Let
\[
    d = S - P , \qquad X = \ell(S) - \ell(P) .
\]
For a user with equilibrium load $p$, current load $x$, and optimal load $b$, let
\[
    u = x - p , \quad q = b - x , \quad T = S + q , \quad
    Y = \ell(T) - \ell(P) + b g(T) - p g(P) .
\]
Let $\lambda_i$ and $\lambda_i^*$ be user $i$'s multipliers at her current best response and at the equilibrium.
Let
\[
    r_i = \ell(T) + b g(T) - \lambda_i , \qquad
    \sigma_i = \ell(P) + p g(P) - \lambda_i^*
\]
be the amounts by which her marginal costs on this link exceed the multipliers.
They are nonnegative, and $r_i b = \sigma_i p = 0$.
Let $M = \max_i \lambda_i$, $\mu = \max_i \lambda_i^*$, and $p_* = \max_i p_i$.
The numbers $M$ and $\mu$ are the same for all links.
On each link, $\mu \le \ell(P) + p_* g(P)$, with equality if $P > 0$.
If $P = 0$, this holds since the marginal cost on an unused link is at least every user's multiplier.
If $P > 0$, each user has the equilibrium load $p_i = (\lambda_i^* - \ell(P))_+ / g(P)$, so a user with a larger multiplier has at least as large a load on every link.
Wan~\cite[Lemma~3.3]{wan2012coalitions} compares users with different demands in a similar way.
The current loads need not be ordered in this way.

For each user, let
\[
    W = u + \alpha_i q , \qquad F = W (Y - X) - g(P) (\chi_i q u + u^2 / 100) .
\]
The main step is to show that on every link
\begin{equation}\label{eq:quartic:link}
    \sum_i (F_i - W_i r_i) + d (M - \mu) + \gamma d X \ge 0 .
\end{equation}

\paragraph{Convergence.}
We first show that \eqref{eq:quartic:link} implies convergence.
We sum it over the links.
The terms $d (M - \mu)$ cancel, since the total demand is fixed.
For each user, $\sum_e W_i = 0$ and $p_i \sigma_i = 0$, so
\[
    \sum_e W_i (Y_i - r_i) = \sum_e W_i (\lambda_i - \lambda_i^* - \sigma_i)
    = -\sum_e (x_i + \alpha_i q_i) \sigma_i .
\]
On each link, $\sum_i W_i = d + \beta \dot S$.
Let
\[
    V = \sum_e \left[\beta \int_P^S (\ell(s) - \ell(P)) \dd s
    + \sum_i \left(\frac{\chi_i}{2 a_i} g(P) u_i^2 + \beta \sigma_i x_i\right)\right] .
\]
Since $\dot x_i = a_i q_i$, we obtain
\[
    \dot V \le -\sum_e \left[\frac{1}{50} d X
    + \sum_i \left(\frac{1}{100} g(P) u_i^2 + x_i \sigma_i\right)\right]
    \le -\frac{a V}{100} .
\]
The last inequality uses $\chi_i / (2 a_i) \le 1 / a$ and $\int_P^S (\ell(s) - \ell(P)) \dd s \le d X$.
Thus $V$ decays exponentially.
On links with $P > 0$, it bounds the squares of all differences $u_i$.
On links with $P = 0$, the integral in $V$ is $d_e S^5 / 5$.
Hence the distance to the equilibrium is $O(e^{-a t / 500})$, and \cref{app:rates:links} gives a sharper local bound.

\paragraph{Proof of \eqref{eq:quartic:link}.}
We distribute the term $\gamma d X$ among the users with coefficients $\kappa_i$, which we choose according to the following table.
If the total load on the link is below its equilibrium value, we use rows A and B, where A is for a user whose multiplier is $M$.
If it is above the equilibrium value, we use rows C and D, where C is for a user with the largest equilibrium load.
Row E is for the other users if the best response of this user is zero and the term $-W_j r_j$ for her is not large enough to compensate for $r_j$.

For rows A and B, let
\[
    m = \frac{4 x + p}{4 S + P} , \qquad k = \frac85 \Big(1 + \frac pP\Big) .
\]
For rows C, D, and E, let
\[
    m = \frac{x + 4 p}{S + 4 P} , \qquad k = \frac15 \Big(8 + \frac pP\Big) .
\]
We set a ratio to zero if its denominator is zero.
At the end of the proof, we verify that for $0 \le x \le S$, $0 \le p \le P$, and $b \ge 0$,
\begin{equation}\label{eq:quartic:five}
    F + J + \kappa d X \ge 0
\end{equation}
under the additional conditions and with the coefficients in the following table.
\[
\begin{array}{c|l|c|c}
    & \text{Conditions} & J & \kappa \\ \hline
    \mathrm A & d < 0 & d Y & \gamma - (1 - m) k \\
    \mathrm B & d < 0 & 0 & m k \\
    \mathrm C & d \ge 0 & d Y & \gamma - (1 - m) k \\
    \mathrm D & d \ge 0, \ 2 p \le P & 0 & m k \\
    \mathrm E & d \ge p, \ 2 p \le P & g(P) d (x / S) \min\{0, T - P\} & \gamma m
\end{array}
\]

We now deduce \eqref{eq:quartic:link}.
If $r_i > 0$, then $b_i = 0$ and $-W_i = (\alpha_i - 1) x_i + p_i \ge x_i + p_i$, so the terms $-W_i r_i$ are nonnegative.

Suppose first that $d < 0$, and let $j$ be a user with $\lambda_j = M$.
Then $M \le \ell(T_j) + b_j g(T_j)$ and $\mu = \ell(P) + p_* g(P)$, so
\[
    d (M - \mu) \ge d Y_j + |d| (p_* - p_j) g(P) .
\]
We apply row A to user $j$ and row B to the others.
Since $\sum_i m_i = 1$, the sum of the $\kappa_i$ exceeds $\gamma$ by at most $\frac85 (1 - m_j) (p_* - p_j) / P$.
Multiplied by $d X$, this excess is at most $|d| (p_* - p_j) g(P)$, since $|X| \le P g(P) / 4$.
This proves \eqref{eq:quartic:link}.

Suppose now that $d \ge 0$, and let $j$ be a user with $p_j = p_*$.
Then $2 p_i \le P$ and $k_i \le k_j$ for all $i \ne j$.
If $r_j = 0$ or $-W_j \ge d$, then $d (M - \mu) - W_j r_j \ge d Y_j$.
We apply row C to user $j$ and row D to the others, and the $\kappa_i$ sum to at most $\gamma$.

Otherwise, $r_j > 0$, $b_j = 0$, and $d > p_* + x_j$.
To compensate for $r_j$, we divide $d$ among the users into the amounts
\[
    h_i = p_* \one_{\{i = j\}} + (d - p_*) x_i / S .
\]
If $r_i > 0$, then $h_i \le x_i + p_i \le -W_i$.
Hence
\begin{align*}
    d (M - \mu) - \sum_i W_i r_i
    &\ge \sum_i h_i [\ell(T_i) + b_i g(T_i) - \ell(P) - p_* g(P)] \\
    &\ge g(P) \Big[-p_* x_j + (d - p_*) \sum_i \frac{x_i}{S} (T_i - P)\Big] .
\end{align*}
In the second inequality, we bound $\ell(T_i)$ from below by the tangent of $\ell$ at $P$ and use $T_j - P = d - x_j$.
Since $T_j > P$, we can omit the term with $i = j$ from the last sum.
With the factor $g(P) (d - p_*)$, the other terms sum to at least $\sum_{i \ne j} J_i$, with $J_i$ from row E.
We apply row E to these users.
For user $j$, we have $Y_j - X \le -(x_j + p_*) g(P)$, and hence
\[
    F_j - p_* x_j g(P)
    \ge g(P) \Big[(1 + \chi_j) x_j^2 + p_*^2
    + (1 - \chi_j) x_j p_* - \frac{(x_j - p_*)^2}{100}\Big] \ge 0 ,
\]
since $2 \le \chi_j \le 3$.
This proves \eqref{eq:quartic:link} in the last case.

\paragraph{Verification of \eqref{eq:quartic:five}.}
We divide by $d_e$, so $X = S^4 - P^4$, $g(P) = 4 P^3$, and $Y = T^4 - P^4 + 4 (b T^3 - p P^3)$.
All expressions are affine in $\alpha_i$, so it suffices to consider $(\alpha_i, \chi_i) = (2, 2)$ and $(5, 3)$.
Let $L$ be the denominator of $m$.
We multiply the left side by $100 L P$ and, in row E if $T < P$, also by $S$.
This gives a homogeneous polynomial of degree seven or eight.
The case $S > 0 = P$ follows by continuity, with $p = 0$ and $P$ tending to zero.
For $S = P = 0$, the inequality is immediate.

The program \texttt{quartic\_links.py} shows that these polynomials are nonnegative under the conditions of the table.
It works in the five nonnegative variables $(x, p, b, S - x, P - p)$.
It first divides the domain according to the order of $S$, $P$, and $T$ and the order of $x$ and $p$, and imposes the linear conditions of the row.
In row E, we can omit the case $x \le p$ and $T \le P$.
In this case $p \le d \le x - b \le x$, so $x = p$, which is covered by the case $x \ge p$.

The program then divides each of the resulting cones into simplicial cones.
It finds the extreme rays of a cone by intersecting four independent bounding hyperplanes and keeping the feasible rays.
It then chooses an extreme ray, joins it to every facet that does not contain it, and repeats this on the facets until only simplicial cones remain.
At each step, it tries all choices and keeps a subdivision with the smallest number of simplicial cones.
In total, there are $62$ simplicial cones for the five rows.

On each simplicial cone, the program writes the variables as nonnegative combinations of the five generators and expands the two polynomials, which gives $124$ polynomials in five nonnegative variables.
If all coefficients of such a polynomial are nonnegative, it is nonnegative on the cone.
Otherwise, the program divides the orthant according to the order of two of the variables, writes the larger one as the sum of the smaller one and a nonnegative difference, and repeats the test for both parts.
For all $124$ polynomials, this procedure ends with nonnegative coefficients on every part, in exact integer arithmetic.
This proves \eqref{eq:quartic:five}.
\end{proof}

\subsection{Proofs of Theorems~\ref{thm:future:power} and~\ref{thm:future:markets}}\label{app:thm:future:power:proof}

\begin{proof}
We prove the two theorems together and use the language of Cournot competition.
For parallel links, a market is a link, a firm is a user, and its total output is the user's fixed demand.
We omit all markets in which a firm cannot sell a positive quantity from its action, and all firms whose only feasible output is zero.
We first construct a game with the same best responses, in which the derivatives of the marginal costs are bounded above and below even for large $d$ and small quantities.
Using the comparison with future actions, we then show that every stationary distribution of this game is supported on its equilibrium.
Finally, we prove that the equilibrium is locally attracting.

\paragraph{A game with the same best responses.}
Let $X$ be the total output of firm $i$ and $C_i(X)$ its production cost.
Let $H(w) = w^{1/d}$ for $w \ge 0$ and $H(w) = w$ for $w < 0$.
We replace $C_i(X) - A X$ by the integral $\psi_i(X)$ of the function $-H(A - C_i'(X))$.
Since this function is nondecreasing, $\psi_i$ is convex.
It is also continuous on the feasible interval of totals, since the derivative of a continuous convex function on a compact interval is integrable and $H$ grows at most linearly.
If the total output is fixed, we omit $\psi_i$.
With $s_{ie} = B_e + \sum_{j \ne i} x_{je}$, firm $i$ minimizes
\begin{equation}\label{eq:future:firm}
    \sum_e c_e \int_0^{x_{ie}} F(s_{ie} + w, w) \dd w + \psi_i(X)
\end{equation}
in the new game, where $F$ is defined in \eqref{eq:future:root}.
We show below that this objective is convex.

To see that the best responses are the same, consider a feasible allocation $b_i$ with total $Y$.
Let $M_e = c_e^d T^{d - 1} (T + d b_{ie})$ with $T = s_{ie} + b_{ie}$, so $H(M_e) = c_e F(s_{ie} + b_{ie}, b_{ie})$.
In the original game, $b_i$ is a best response if and only if it minimizes the linear function with the coefficients $M_e - (A - c)$ for some subgradient $c$ of $C_i$ at $Y$.
This is the optimality condition for a convex problem.
An endpoint of the interval of totals at which $C_i$ has no subgradient cannot be optimal.
The subgradients of $\psi_i$ at $Y$ are the numbers $-H(A - c)$ for the subgradients $c$ of $C_i$ at $Y$.
Hence in the new game, $b_i$ is a best response if and only if it minimizes the linear function with the coefficients $H(M_e) - H(A - c)$ for some such $c$.

These two linear functions have the same minimizers.
Indeed, along each edge of the feasible polytope, either one quantity changes, or a quantity is transferred between two markets.
In the first case, whether a function increases or decreases depends on the sign of $M_e - (A - c)$ or of $H(M_e) - H(A - c)$, respectively, and these signs agree.
In the second case, it depends on the order of the two coefficients, which is also the same for both functions.
A vertex minimizes a linear function if and only if the function does not decrease along any edge at this vertex.
Therefore the two functions have the same minimizing vertices and the same minimizing face.
If the total output is fixed, all edges are of the second type, and only the order of the $M_e$ matters.

\paragraph{Bounds on the derivatives.}
For $T > 0$, let $s = b / T$ and
\[
    g(s) = F_b = (1 + d s)^{1/d - 1} , \qquad
    1 + h(s) = F_T = (1 + (d - 1) s) g(s) , \qquad
    g_* = g(1) .
\]
We will use the bounds
\begin{equation}\label{eq:future:derivatives}
    g_* \le g \le 1 , \qquad 0 \le h' \le \frac14 , \qquad
    0 \le h(s) \le \frac23 \sqrt{s g_*} , \qquad
    \frac{\dd}{\dd b} \big[b g(b / T)\big] \ge g_* ,
\end{equation}
where $T - b$ is fixed in the last derivative.
The bounds on $g$ are immediate.
Let $r = 1 - 1 / d$.
Then $h(0) = 0$ and $h'(s) = r d s / (1 + d s)^{1 + r}$, whose maximum over all $s \ge 0$ is $(r / (1 + r))^{1 + r} \le 1 / 4$.
Since $(1 + d s)^{1/d} \le (1 + d)^{1/d}$, integrating $h'$ and using the Cauchy--Schwarz inequality gives
\[
    h(s) \le g_* \int_0^{d s} \frac{w}{(1 + w)^2} \dd w , \qquad
    h(s)^2 \le g_*^2 d s \int_0^\infty \frac{w^2}{(1 + w)^4} \dd w
    = \frac{g_*^2 d s}{3} .
\]
The third bound follows since $d g_* \le 4 / 3$.
Indeed,
\[
    \log(d g_*) \le \frac1d \Big(\log(1 + d) - \frac{d}{1 + d}\Big)
    = \frac1d \int_0^d \frac{w}{(1 + w)^2} \dd w \le \frac14 .
\]
Finally, the last derivative equals $g(s) (1 + s + (d - 1) s^2) / (1 + d s)$, which decreases to $g_*$ on $[0, 1]$.

If the other firms' quantities are fixed, the derivative of $F$ in the firm's own quantity is $1 + h + g \ge 1$.
Thus \eqref{eq:future:firm} is uniformly strongly convex in the firm's quantities.
The marginal costs $c_e F$ are Lipschitz continuous, also at zero, since the derivatives of $F$ are bounded for $0 \le b \le T$.
Comparing the optimality conditions for two profiles of the other firms, in which the private costs $\psi_i$ cancel, we see that the best responses are Lipschitz continuous.
In particular, trajectories are unique.

The marginal costs are also strongly monotone.
On market $e$, the contribution to the quadratic form of their derivative in a direction $w$ with $W = \sum_i w_i$, divided by $c_e$, is
\begin{equation}\label{eq:future:strong}
    W^2 + \sum_i g_i w_i^2 + W \sum_i h_i w_i
    \ge \frac23 \Big(W^2 + g_* \sum_i w_i^2\Big) ,
\end{equation}
where $g_i$ and $h_i$ are the values of $g$ and $h$ at the current market shares.
This follows from \eqref{eq:future:derivatives} and the Cauchy--Schwarz inequality, since the shares sum to at most one.
We can integrate along the segment between two profiles, since a total that vanishes at an interior point of the segment is zero on the whole segment.
Hence the equilibrium is unique, also with the private costs.

\paragraph{Averaging the comparison with future actions.}
Consider a stationary distribution, and fix a market.
We use \cref{lem:future:identity} with $\delta = 3 / 4$ and $\alpha = 7 / 4$, and we write $\int$ for the integral with respect to $y^{-\delta} \dd y$ and the stationary distribution.
Let $u_i$, $v_i$, $z_i$, and $R_i$ be the functions in the lemma for firm $i$, and let
\[
    U = B_e + \rho + \sum_i u_i , \qquad V = U_y , \qquad Z = U_t ,
\]
where the constant $\rho > 0$ avoids zero denominators and will tend to zero.
For the function $A$ in the lemma, we take
\[
    A_i = F(U + \delta \tau_i v_i, u_i + \delta \tau_i v_i) .
\]
At $y = 0$, the second argument is the best response, and the first one is the total at the best response plus $\rho$.
By \cref{lem:future:feasible}, the second argument is nonnegative for all $y$, and the first one exceeds it by at least $\rho$.

Let $s_i = u_i / U$ and $e_i = \delta \tau_i v_i / U$.
Let $g_i$ and $h_i$ be the values of $g$ and $h$ at the share $(s_i + e_i) / (1 + e_i)$, and let $\bar g_i$ and $\bar h_i$ be the averages of $g$ and $h$ at the shares $(s_i + \theta e_i) / (1 + \theta e_i)$ over $0 \le \theta \le 1$.
Then \eqref{eq:future:pair} gives
\begin{align}
    \frac{\alpha}{\Gamma(\alpha)} \sum_i \E[A_i(t, 0) \, \mathcal D x_i(t)]
    ={}& \int \Big[V^2 + \sum_i (1 + h_i + g_i) \tau_i y R_i^2\Big] \notag\\
    &+ \int \sum_i \Big(g_i v_i^2 + \frac{\bar g_i - g_i}{\delta} v_i z_i\Big)
    + \frac1\delta \int \sum_i \big(h_i y R_i V + \bar h_i v_i Z\big) .
    \label{eq:future:power}
\end{align}
To see this, note that the derivative of $A_i$ in $y$ is $(1 + h_i) V + g_i v_i + \delta \tau_i (1 + h_i + g_i) R_i$.
For the derivative in $t$, we write $A_i = \Phi(U, u_i, v_i)$.
By stationarity, the expected time derivative of $v_i A_i - \int_0^{v_i} \Phi(U, u_i, w) \dd w$ is zero, so
\[
    \E[v_i \partial_t A_i] = \E\big[v_i \big((1 + \bar h_i) Z + \bar g_i z_i\big)\big] .
\]
We insert these expressions and use $z_i = \delta v_i - y R_i$.
For fixed $\rho$, all derivatives satisfy the bounds in \cref{lem:future:identity}.

The first integral in the second line of \eqref{eq:future:power} is at least $g_* \int \sum_i v_i^2$.
To see this, let $b = u_i + \delta \tau_i v_i$, and write $g(w)$ for the value of $g$ at the share $w / (U - u_i + w)$.
The best response of firm $i$ is nonnegative, so averaging it gives $z_i \ge -u_i / \tau_i$.
Since $g$ is nonincreasing, we obtain for $v_i \ne 0$
\[
    g(b) + \frac{(\bar g_i - g(b)) z_i}{\delta v_i}
    \ge g(b) - \frac{(\bar g_i - g(b)) u_i}{b - u_i}
    \ge \frac{b g(b) - u_i g(u_i)}{b - u_i} \ge g_* .
\]

\paragraph{Bounding the last integral.}
Let
\[
    I_V = \int V^2 , \qquad I_v = \int \sum_i v_i^2 , \qquad
    I_R = \int \sum_i \tau_i y R_i^2 .
\]
These integrals are finite by the estimates in the proof of \cref{lem:future:identity}.
For each firm, and also for the total, \eqref{eq:future:pde} implies
\begin{equation}\label{eq:future:norms}
    \int z^2 = \int v z = \frac{1 + \delta}{2} \int v^2 , \qquad
    \int (y R)^2 = \frac{1 - \delta}{2} \int v^2 .
\end{equation}
For the first equality, we replace one factor $z$ by $\delta v - y R$, integrate by parts in $y$, and use $\E[v v_t] = 0$.
Integrating $y v R$ by parts gives the second equality, and expanding $(\delta v - z)^2$ gives the last one.

We also need the estimate
\begin{equation}\label{eq:future:cube}
    I_+ := \int \sum_{i \colon v_i > 0} \frac{\tau_i v_i^3}{u_i} \le 120 I_R .
\end{equation}
To prove it for one firm, we omit its index and replace $u$ in the denominator by $u + \zeta$ with $\zeta > 0$.
Where $v > 0$, let $w = y v / (u + \zeta)$, $r = y R / v$, and $\lambda = \tau v^3 / (u + \zeta)$.
Differentiating the kernel shows that $w \le \alpha$.
The integrals of $\lambda I_1$ and $\lambda I_2$ over this set are zero, where
\[
    I_1 = \tfrac14 + 3 r - w , \qquad I_2 = -\tfrac34 w + (3 - 2 w) r + 6 r^2 .
\]
For $I_1$, we integrate the derivative of $y^{1 - \delta} \tau (v_+)^3 / (u + \zeta)$ in $y$, where $v_+ = \max\{v, 0\}$.
For $I_2$, we use that the expected time derivative of $\mathcal G = \tau y (v_+)^3 / (u + \zeta)$ is zero.
After integrating the term $\mathcal G_v v_t$ by parts in $y$, this gives $\int (\mathcal G_u z + y R \, \partial_y \mathcal G_v) = 0$.
The boundary terms are zero by the estimates in the proof of \cref{lem:future:identity}.
Now
\[
    \frac{r^2}{w} + \frac{I_1 / 2 - I_2}{15}
    = \frac{1}{120} + \frac{w}{60} + \frac{2 w - 3 / 2}{15} r
    + \Big(\frac1w - \frac25\Big) r^2 \ge \frac{1}{120} ,
\]
since $|2 w - 3 / 2| \le 2$ and $1 - 2 w / 5 \ge 3 / 10$.
We multiply by $\lambda$ and integrate, using $\lambda r^2 / w = \tau y R^2$.
Summing over the firms and letting $\zeta$ tend to zero proves \eqref{eq:future:cube}.

We now bound the last integral in \eqref{eq:future:power}.
If $v_i \le 0$, then $h_i$ and $\bar h_i$ are at most $\frac23 \sqrt{s_i g_*}$ by \eqref{eq:future:derivatives}.
If $v_i > 0$, we have to add $e_i / (4 (1 + e_i))$ to the bound for $h_i$ and $e_i / (4 (2 + e_i))$ to the bound for $\bar h_i$.
This follows from $h' \le 1 / 4$ and, for $\bar h_i$, Jensen's inequality for the average over $\theta$.
By the Cauchy--Schwarz inequality and \eqref{eq:future:norms}, the contribution of the bound $\frac23 \sqrt{s_i g_*}$ to the last integral, including the factor $1 / \delta$, is at most
\[
    \frac{2 \sqrt{g_* I_V I_v}}{3 \delta}
    \left(\sqrt{\frac{1 - \delta}{2}} + \sqrt{\frac{1 + \delta}{2}}\right)
    \le \frac76 \sqrt{g_* I_V I_v} .
\]
For the additional terms, $y v_i \le \alpha u_i$ gives
\[
    \sum_{i \colon v_i > 0} \frac{y}{\tau_i} \frac{e_i^2}{(1 + e_i)^2}
    \le \frac\delta4 \sum_{i \colon v_i > 0} \frac{y v_i}{U} \le \frac{\delta \alpha}{4} ,
    \qquad
    \bigg(\sum_{i \colon v_i > 0} \frac{e_i v_i}{2 + e_i}\bigg)^2
    \le \sum_{i \colon v_i > 0} \frac{e_i v_i^2}{8 s_i}
    = \frac\delta8 \sum_{i \colon v_i > 0} \frac{\tau_i v_i^3}{u_i} .
\]
By \eqref{eq:future:norms} and \eqref{eq:future:cube}, their contribution is at most
\[
    \frac{1}{4 \delta} \left(\sqrt{\frac{\delta \alpha I_V I_R}{4}}
    + \sqrt{\frac{\delta \alpha I_V I_+}{16}}\right) \le \frac54 \sqrt{I_V I_R} .
\]
Hence the left side of \eqref{eq:future:power} is at least
\[
    I_V + g_* I_v + I_R - \tfrac76 \sqrt{g_* I_V I_v} - \tfrac54 \sqrt{I_V I_R} .
\]
Since $49 / 144 + 25 / 64 < 1$, this is positive unless $I_V = I_v = I_R = 0$.

We let $\rho$ tend to zero on the left side, multiply by $c_e$, and sum over the markets.
By \eqref{eq:future:stationary}, the sum is at most zero, so $I_v = 0$ on every market.
Thus almost surely $v_i = 0$ for all $y > 0$, and letting $y$ tend to zero shows that all velocities are zero.
Every stationary distribution is therefore supported on the unique equilibrium.
In particular, the equilibrium is a limit point of every trajectory.

\paragraph{Local attraction.}
We first consider a market whose total quantity at the equilibrium, including the background quantity, is zero.
We show that every best response of a firm with access to this market is zero in all markets.
Consider such a firm.
If it had positive output at the equilibrium, it could profitably transfer a small quantity to this market from a market with a positive marginal cost.
Hence its output at the equilibrium is zero.
Its marginal production cost at zero is then at least $A$, since otherwise a small sale in this market would be profitable.
By convexity, its best response is therefore always zero, and its initial output decays exponentially.
For parallel links, where the total output of each user is fixed and positive, there is no such market.

Let $\mathcal G$ be the sum of the firms' gains in the game \eqref{eq:future:firm} with weights $a_i$, and let $\xi_i = \dot x_i$.
Let $\sigma_i$ be the inner product of the vector of firm $i$'s marginal costs $c_e F$ at $b_i$ with $x_i - b_i$, plus $\psi_i(X) - \psi_i(Y)$.
By optimality, $\sigma_i \ge 0$.
Since \eqref{eq:future:firm} is uniformly strongly convex and the derivatives of the marginal costs are bounded, $\mathcal G$ is bounded above and below by positive constants times $\sum_i (\sigma_i + \|b_i - x_i\|^2)$.
Let $\widetilde g_{ie}$ and $\widetilde h_{ie}$ be the averages of $g$ and $h$ along the segment from $x_i$ to $b_i$, with the quantities of the other firms fixed.
If the total quantity in a market is zero on the whole segment, we use the values of $g$ and $h$ at zero, since the corresponding velocity is zero.
As in \eqref{eq:rows}, differentiating $\mathcal G$ gives at almost every time
\begin{equation}\label{eq:future:local}
    \dot{\mathcal G} \le -\sum_i a_i^2 \sigma_i -
    \sum_e c_e \bigg(\sum_i \widetilde g_{ie} \xi_{ie}^2
    + W_e \sum_i (1 + \widetilde h_{ie}) \xi_{ie}\bigg) , \qquad W_e = \sum_i \xi_{ie} .
\end{equation}
Here we use the envelope theorem for the optimal value and the inequality $\partial_t \psi_i(X) \le a_i (\psi_i(Y) - \psi_i(X))$, which follows from convexity.
Along the segment, the derivative of the marginal cost is $c_e (1 + h + g)$ in the firm's own quantity and $c_e (1 + h)$ in the quantity of the other firms.
These derivatives are bounded even as the total tends to zero, so we can differentiate under the integral.
Moreover, $\psi_i$ is locally Lipschitz continuous near the total output at the equilibrium, since an endpoint at which it has no finite slope cannot be optimal.

On a market with a positive total at the equilibrium, the bound \eqref{eq:future:strong} holds near the equilibrium for the averages $\widetilde g_{ie}$ and $\widetilde h_{ie}$ with a smaller positive constant, by continuity.
On the other markets, all velocities are nonpositive, so the second term in the parentheses in \eqref{eq:future:local} is nonnegative.
Therefore $\dot{\mathcal G} \le -c \, \mathcal G$ near the equilibrium for some $c > 0$, and trajectories that start in a sufficiently small sublevel set of $\mathcal G$ stay near the equilibrium.
Every trajectory enters such a set, since the equilibrium is one of its limit points.
Integrating the velocities, we see that the quantities converge exponentially.
The original costs are locally Lipschitz continuous near the equilibrium, so the original Nash gap decays exponentially as well.
We give explicit rates in \cref{app:rates:markets}.
\end{proof}

\subsection{Lottery Blotto and Trading Post near the Boundary}\label{app:boundary}

In Lottery Blotto and Trading Post, best responses do not exist at some profiles on the boundary.
We show that trajectories stay away from these profiles.
We use the language of Lottery Blotto.
For Trading Post, a battlefield is a good, a score is a bid, and a winning probability is a share of a good.

We call a profile \emph{regular} if at least two players spend positive amounts on each battlefield.
At a regular profile, the opponents of each player have a positive total score $s$ on every battlefield.
Her score is a strictly increasing concave function of her expenditure, and $z \mapsto z / (z + s)$ is strictly increasing and strictly concave for $s > 0$.
Hence her utility is strictly concave in her expenditures.
The same holds in Trading Post with CES preferences wherever the utility is finite, since the utility from a share in \eqref{eq:ces} is strictly increasing and concave.

\begin{lemma}\label[lemma]{lem:blotto:limits}
Consider Lottery Blotto with general scores as in \cref{sec:model:blotto} or Trading Post with CES preferences as in \eqref{eq:ces}, with positive budgets and values.
The Nash equilibria form a nonempty compact set of regular profiles.
For any positive speeds, a trajectory from a regular profile stays regular and all its limit points are regular.
In particular, if the trajectory converges, its limit is a Nash equilibrium.
\end{lemma}

\begin{proof}
We first describe the best responses when the opponents' score on a battlefield tends to zero.
We then show that no battlefield becomes empty and that at least two players keep spending on each battlefield.
Finally, we prove the claims about equilibria.

\paragraph{Best responses at the boundary.}
Fix a player $i$, let $s_j$ be the total score of her opponents on battlefield $j$, and let $b_i(s)$ be her best response.
If $s_j$ is small, she spends little on battlefield $j$ but wins it with a probability close to one.
To make this precise, we extend $b_i$ continuously to vectors $s$ with zero coordinates.
For this purpose only, we suppose that she wins each battlefield with $s_j = 0$ with probability one, whatever she spends there.

For given $s$, the extended utility is upper semicontinuous on the compact set of feasible allocations and finite if all expenditures are positive.
Hence it has a maximizer with a finite value, even for CES preferences with $f_{\alpha_i}(0) = -\infty$.
The opponents spend their whole budgets, so at least one $s_j$ is positive.
At a maximizer, the player spends nothing on battlefields with $s_j = 0$, since she could spend this amount profitably on a battlefield with $s_j > 0$.
On the battlefields with $s_j > 0$ her utility is strictly concave, so the maximizer is unique.
We denote it by $b_i(s)$ as well.

To show that $b_i$ is continuous, consider a sequence of score vectors that converges to $s$.
We pass to a subsequence along which the best responses converge to an allocation $y$ and the winning probabilities converge.
On each battlefield with $s_j > 0$, the limit is the winning probability for $y$ against $s$, and on the other battlefields it is at most one.
Thus the limit of the optimal utilities is at most the extended utility of $y$.
Conversely, for a fixed allocation with positive expenditures, the utility is continuous in the opponents' scores.
Such allocations approximate the optimal extended utility, since we can mix the maximizer with an allocation that has positive expenditures.
Hence the limit of the optimal utilities equals the optimal extended utility, so $y = b_i(s)$, and the winning probability on every battlefield with $s_j = 0$ tends to one.
This proves continuity, and for positive scores that tend to zero it gives
\begin{equation}\label{eq:blotto:small}
    b_{ij}(s) \longrightarrow 0 ,
    \qquad
    \frac{f_{ij}(b_{ij}(s))}{s_j} \longrightarrow \infty
    \quad\text{as } s_j \downarrow 0 .
\end{equation}
By compactness, the convergence is uniform in the other scores.

\paragraph{No battlefield becomes empty.}
Fix a battlefield and suppress its index.
If the scores are linear and the total spending is small, then the opponents of some player spend at least half of it.
By \eqref{eq:blotto:small}, this player's optimal expenditure is much larger than the total.
For general scores, we measure each player's expenditure in units of the amount that she needs for a common small score $\delta$.
Let
\[
    q_i = f_i^{-1}(\delta) , \qquad L_\delta = \sum_i \frac{x_i}{q_i} .
\]
We claim that $\dot L_\delta > 0$ whenever $L_\delta = 1$ and $\delta$ is sufficiently small.

Suppose that $L_\delta = 1$.
Then every player has a score of at most $\delta$, and some player $k$ spends at least $q_k / n$.
By concavity, her score is at least $\delta / n$.
Consider a player $i \ne k$.
The total score of her opponents is between $\delta / n$ and $(n - 1) \delta$.
By \eqref{eq:blotto:small}, the score at her best response exceeds $(\amax / \amin) \delta$ if $\delta$ is sufficiently small.
By concavity, this requires $b_i > (\amax / \amin) q_i$.
Consequently,
\[
    \dot L_\delta
    = \sum_h a_h \frac{b_h - x_h}{q_h}
    \ge \amin \frac{b_i}{q_i} - \amax L_\delta > 0 .
\]
This calculation also holds for the extended best responses.

Now consider a trajectory from a regular profile.
We choose $\delta$ small enough that initially $L_\delta > 1$ on every battlefield.
Then $L_\delta$ stays at least one on every battlefield, so no battlefield is empty at a limit point.
At every finite time the profile is regular by \eqref{eq:average}, which also bounds the initially positive expenditures away from zero on each bounded time interval.
Hence the trajectory exists for all times.

\paragraph{At least two players keep spending.}
Consider a complete trajectory of the extended dynamics in the limit set.
Suppose that only one player spends on some battlefield at some time.
Since positive expenditures stay positive, the other players have never spent anything there before, so her best response there has always been zero.
Going backward in time, her expenditure therefore grows exponentially and exceeds her budget, which is a contradiction.
Thus every limit point is regular.
If the trajectory converges, then the complete trajectory through its limit is constant, so the limit is a Nash equilibrium.

\paragraph{The set of Nash equilibria.}
Every Nash equilibrium is regular.
Indeed, each player has a finite utility, since an allocation with positive expenditures guarantees one.
On an empty battlefield, a player could win outright by transferring a sufficiently small amount to it.
A player who is the only one to spend on a battlefield could profitably transfer a part of this amount to a battlefield on which others spend.

To prove existence, choose $\delta$ as above for some profile with positive expenditures, and let $K$ be the nonempty compact convex set of profiles with $L_\delta \ge 1$ on each battlefield.
Let $\Psi$ be the continuous vector field of the extended dynamics.
For all sufficiently small $h > 0$, the map $x \mapsto x + h \Psi(x)$ sends $K$ into itself.
Indeed, for $h \le 1 / \amax$, each player moves toward a feasible allocation by a fraction of the way.
Near the boundary $L_\delta = 1$, the step increases $L_\delta$, since $\dot L_\delta$ is positive and continuous there.
On the rest of $K$, $L_\delta - 1$ is bounded away from zero and $\Psi$ is bounded.
By Brouwer's theorem, the map has a fixed point in $K$.
At this profile, no battlefield is empty, and if only one player spent on some battlefield, her best response there would be zero.
Hence the profile is regular, and it is a Nash equilibrium.

Finally, every Nash equilibrium belongs to $K$.
Otherwise $L_\delta < 1$ on some battlefield, and by decreasing $\delta$ we could reach $L_\delta = 1$, where $\dot L_\delta > 0$ is impossible at an equilibrium.
Hence the set of Nash equilibria is the set of zeros of $\Psi$ in $K$, which is compact.
\end{proof}

\subsection{Proof of Theorem~\ref{thm:ces}}\label{app:thm:ces:proof}
\begin{proof}
We prove convergence under each of the three conditions and construct the counterexamples in \cref{app:ces:lower,app:ces:upper}.
If the other buyers' total bid $s$ on a good is positive and $\alpha_i > 0$, the marginal utility of buyer $i$ at a bid $b$ on this good is
\begin{equation}\label{eq:abudget:N1}
    \frac{v s}{b^{\alpha_i} (s + b)^{2 - \alpha_i}} ,
\end{equation}
where $v$ is her value for the good.
It decreases strictly from infinity as $b$ increases from zero.
Hence if the other buyers' total bids are positive on all goods, the best response of buyer $i$ is unique, assigns a positive bid to every good, and equalizes her marginal utilities on all goods.
By the implicit function theorem, it depends analytically on these totals.

By \cref{lem:blotto:limits}, an equilibrium exists, and at every equilibrium each buyer faces a positive total bid of the other buyers on each good.
Since $\alpha_i > 0$ under each of the three conditions, \eqref{eq:abudget:N1} implies that all equilibrium bids are positive.
Thus we can compare bids with their equilibrium values using ratios.

\paragraph{Part (i).}
Fix a buyer and two vectors of the other buyers' total bids, and interpolate linearly between their logarithms as in \cref{sec:budget:ces}.
Along this path, the rates of change $Y_j$ of the logarithms of the totals are constant.
Let $Z_j$ be the rate of change of the logarithm of the optimal bid $b_j$, and let $H_j$ be the absolute value of the elasticity of the marginal utility at this bid.
Since the other buyers' total budget is the same for both vectors, $Y$ has entries of both signs unless it is zero.
The totals along the path need not have the same sum, but the buyer's own budget is fixed, so \eqref{eq:log} applies along the path.
Since $1 < H_j \le 2$ at a positive optimal bid, the normalized weights $(b_j / H_j) / \sum_k (b_k / H_k)$ in \eqref{eq:log} are bounded below by some $\eta > 0$ if the totals and the bids lie in a compact set of positive vectors.
The numbers $-(H_j - 1) Y_j$ have absolute values of at most $\|Y\|_\infty$.
If their weighted average $c$ is nonzero, at least one of them has the opposite sign.
Hence $|c| \le (1 - \eta) \|Y\|_\infty$, and \eqref{eq:log} gives $\|Z\|_\infty \le (1 - \eta / 2) \|Y\|_\infty$.

Let $x^*$ be an equilibrium, fix $R > 0$, and let $D = \|\log(x / x^*)\|_\infty$ be the distance between a profile $x$ of bids and $x^*$ in logarithmic coordinates.
The change in the logarithm of a total of the other buyers' bids lies between the smallest and the largest change in the logarithms of the individual bids in this total.
Integrating the bound on $\|Z\|_\infty$ along the path therefore shows that on the set where $D \le R$, the profile of best responses has distance at most $\theta D$ from $x^*$ for some $\theta < 1$.
In particular, there is no second equilibrium in this set, so the equilibrium is unique.

For the dynamics, consider a bid $x_{ij}$ with $\log(x_{ij} / x^*_{ij}) = D > 0$.
Its best response satisfies $b_{ij} / x_{ij} \le e^{-(1 - \theta) D}$, so $\ddt \log x_{ij} = a_i (b_{ij} / x_{ij} - 1) \le -a_i (1 - e^{-(1 - \theta) D})$.
Similarly, a bid with $\log(x_{ij} / x^*_{ij}) = -D$ satisfies $\ddt \log x_{ij} \ge a_i (1 - e^{-(1 - \theta) D})$.
Hence the upper right derivative of $D$ satisfies
\[
    D^+ D \le -\amin \big(1 - e^{-(1 - \theta) D}\big) ,
\]
and trajectories do not leave the set where $D \le R$.
We choose $R \ge D(0)$ and let $k = 1 - \theta > 0$ for this set.
The upper right derivative of $e^{k D} - 1$ is at most $-k \amin (e^{k D} - 1)$, so
\[
    e^{k D(t)} - 1 \le \big(e^{k D(0)} - 1\big) e^{-k \amin t} \qquad (t \ge 0) .
\]
On this set, $D$ is bounded above and below by constant multiples of the Euclidean distance to the equilibrium, which therefore decays with exponent $k \amin$.
Since the equilibrium bids are positive and the best responses are smooth, \cref{lem:rates:gains} gives the exponent $2 k \amin$ for the Nash gap.

\paragraph{A common argument for parts (ii) and (iii).}
Fix an equilibrium $x^*$, for part~(ii) one at which no buyer receives more than $3 / 4$ of any good.
Let $s_{ij}$ be the other buyers' total bid on good $j$, and let $b_{ij}$ be buyer $i$'s optimal bid.
We compare her current bid, her optimal bid, and the other buyers' total with their equilibrium values using the ratios
\[
    y_{ij} = \frac{x_{ij}}{x_{ij}^*} , \qquad
    t_{ij} = \frac{b_{ij}}{x_{ij}^*} , \qquad
    u_{ij} = \frac{s_{ij}}{s_{ij}^*} .
\]
Let $V(y) = y - 1 - \log y$, and let $R_{ij} = 1 - p_{ij}^*$ be the combined share of the other buyers at the equilibrium.
For each buyer, we will prove
\begin{equation}\label{eq:ces:shares}
    \sum_j x_{ij}^* R_{ij} V(t_{ij})
    \le \sum_j x_{ij}^* R_{ij} V(u_{ij}) ,
\end{equation}
with equality only if $t_{ij} = u_{ij} = 1$ for every good.

The weights are chosen such that we can sum this comparison over the buyers.
On each good, $u_{ij}$ is the average of the $y_{kj}$ over $k \ne i$ with weights $p_{kj}^* / R_{ij}$.
Thus for any convex function $f$, Jensen's inequality gives
\begin{equation}\label{eq:ces:average}
    \sum_i x_{ij}^* R_{ij} f(u_{ij})
    \le \sum_k x_{kj}^* R_{kj} f(y_{kj}) ,
\end{equation}
since $\sum_{i \ne k} x_{ij}^* p_{kj}^* = x_{kj}^* R_{kj}$.
Let
\[
    L(x) = \sum_{i, j} \frac{x_{ij}^* R_{ij}}{a_i} V(y_{ij}) .
\]
Since $\dot y_{ij} = a_i (t_{ij} - y_{ij})$, the convexity of $V$ together with \eqref{eq:ces:shares} and \eqref{eq:ces:average} gives
\[
    \dot L \le \sum_{i, j} x_{ij}^* R_{ij} \big(V(t_{ij}) - V(y_{ij})\big) \le 0 .
\]
By strict convexity, equality in the first inequality requires $y_{ij} = t_{ij}$, and by \eqref{eq:ces:shares}, equality in the second requires $t_{ij} = 1$.
Thus $L$ strictly decreases except at $x^*$.
Since its sublevel sets are compact sets of positive bids, this proves both uniqueness and convergence.

It remains to prove \eqref{eq:ces:shares}.
Let $\lambda_i$ and $\lambda_i^*$ be the multipliers of buyer $i$'s budget constraint at her best response and at the equilibrium, and let $\mu_i = \lambda_i / \lambda_i^*$.
Both allocations exhaust her budget, so $\sum_j x_{ij}^* (t_{ij} - 1) = 0$.
We can therefore add a multiple of $x_{ij}^* (t_{ij} - 1)$ to each term on the right of \eqref{eq:ces:shares}, as long as we use the same factor for every good.
We choose this factor as a function $g_i(\mu_i)$.
Omitting the indices of $t$, $u$, and $R$, it then suffices to show on each good that
\begin{equation}\label{eq:ces:multiplier}
    R \big(V(t) - V(u)\big) \le (t - 1) g_i(\mu_i) ,
\end{equation}
with equality only if $t = u = 1$.
For part~(ii), $g_i(\mu_i)$ is one minus a power of $\mu_i$, and for part~(iii), it is a multiple of $-\log \mu_i$.

\paragraph{Part (ii).}
Let $h = 1 / \alpha_i \in (0, 1]$ and $g_i(\mu) = 1 - \mu^h$.
Let $z = u / t$ and $d = 1 - R + R z$.
Then $t d = (b + s) / (x^* + s^*)$ is the total bid after buyer $i$ alone switches to her best response, divided by the equilibrium total.
By \eqref{eq:abudget:N1},
\[
    \mu_i^h = \frac{u^h (t d)^{1 - 2 h}}{t}
    = d \left(\frac{z}{t d^2}\right)^h .
\]
Thus \eqref{eq:ces:multiplier} becomes
\begin{equation}\label{eq:ces:power}
    R \big(V(t) - V(u)\big)
    \le (t - 1) \left[1 - d \left(\frac{z}{t d^2}\right)^h\right] .
\end{equation}
For fixed $t$, $u$, and $R$, the right side is monotone in $h$, so it suffices to consider $h = 0$ and $h = 1$.
For $h = 0$, the difference between the right and the left side is $R V(z)$.
For $h = 1$, it is
\[
    R V(z) + d (t - 1) \left(1 - \frac{z}{t d^2}\right)
    \ge R V(z) - d \left(1 - \frac{\sqrt z}{d}\right)^2 ,
\]
since $t + z / (t d^2) \ge 2 \sqrt z / d$.
With $r = \sqrt z$, the last expression equals
\[
    2 r - 1 - 2 R \log r - \frac{r^2}{1 - R + R r^2} .
\]
By the bound on the shares, $R \in [1 / 4, 1]$.
The expression is concave in $R$, so it suffices to consider the endpoints of this interval.
At $R = 1$ it equals $2 V(r)$, and at $R = 1 / 4$ it equals
\[
    \frac12 \left(V(r) + \frac{3 (r - 1)^3}{3 + r^2}\right) .
\]
This is positive for $r > 1$.
For $0 < r < 1$, it is positive since
\[
    V(r) = \int_r^1 \frac{1 - s}{s} \dd s
    > \int_r^1 3 (1 - s)^2 \dd s = (1 - r)^3 ,
\]
where we use $3 s (1 - s) < 1$.
Thus if $z \ne 1$, \eqref{eq:ces:power} is strict for both $h = 0$ and $h = 1$.
If $z = 1$, the inequality reduces to $(t - 1) (1 - t^{-h}) \ge 0$, with equality for $h > 0$ only at $t = 1$.

\paragraph{Part (iii).}
Let $S_j^* = \sum_i x_{ij}^*$ and $\rho_i = \min_j R_{ij}$.
We first show that
\begin{equation}\label{eq:ces:rivals}
    \frac{R_{ij}}{\rho_i} \le \Gamma^{1 / (1 + \min_k \alpha_k)} \le 2 .
\end{equation}
Let $\ell$ be a good with $R_{i \ell} = \rho_i$, and suppose that $r = R_{ij} / R_{i \ell} > 1$.
The shares of the buyers other than $i$ sum to $R_{ij}$ on good $j$ and to $R_{i \ell}$ on good $\ell$, so some buyer $k \ne i$ has $p_{kj}^* / p_{k \ell}^* \ge r$.
By \eqref{eq:abudget:N1}, for both $h = i$ and $h = k$,
\[
    \frac{v_{hj}}{v_{h \ell}} =
    \frac{S_j^*}{S_\ell^*} \cdot \frac{R_{h \ell}}{R_{hj}}
    \left(\frac{p_{hj}^*}{p_{h \ell}^*}\right)^{\alpha_h} .
\]
For buyer $k$, the last two factors have a product of at least $r^{\alpha_k}$, since $R_{k \ell} > R_{kj}$.
For buyer $i$, their product is at most $1 / r$.
Dividing the two equations proves \eqref{eq:ces:rivals}.

Let $c_i = \alpha_i - 2 \ge 0$.
On one good, let $w = (1 - R) t + R u$ be the total bid after buyer $i$ alone switches to her best response, divided by the equilibrium total.
Taking logarithms in \eqref{eq:abudget:N1} gives
\[
    -\log \mu_i = \log t + \log(t / u) + c_i \log(t / w) .
\]
For any $z > 0$,
\[
    (t - 1) \log(t / z) \ge V(t) - V(z) ,
\]
since the difference is $t \log(t / z) - t + z \ge 0$, with equality only if $t = z$.
We apply this inequality with $z = 1$, $z = u$, and $z = w$, and we bound $V(w)$ by $(1 - R) V(t) + R V(u)$ using convexity.
Let $H = 2 + c_i R$, which is the elasticity in \eqref{eq:log} at the equilibrium.
Then
\[
    -(t - 1) \log \mu_i \ge H V(t) - (H - 1) V(u) ,
\]
with equality only if $t = u = 1$.

In \eqref{eq:ces:multiplier}, the terms $V(t)$ and $V(u)$ have the same coefficient $R$.
Since $V$ is nonnegative, it suffices to find a number $d_i > 0$ such that for all goods
\begin{equation}\label{eq:ces:sandwich}
    d_i (H - 1) \le R \le d_i H .
\end{equation}
Let $d_i = 1 / (c_i + 1 / \rho_i)$.
Then $H - R / d_i = 2 - R / \rho_i$ lies in $[0, 1]$ by \eqref{eq:ces:rivals}, which proves \eqref{eq:ces:sandwich}.
Hence \eqref{eq:ces:multiplier} holds with $g_i(\mu) = -d_i \log \mu$.
This completes the proof of convergence, and \cref{prop:rates:ces:shares} gives the rates for parts~(ii) and~(iii).
\end{proof}

\subsection{Proof of Theorem~\ref{thm:leontief}}\label{app:thm:leontief:proof}
\begin{proof}
Let $S_j = \sum_i x_{ij}$ be the total spending on good $j$, and let $s_{ij} = S_j - x_{ij}$ be the spending of the buyers other than $i$.
We call the pairs $(i, j)$ with $j \in J_i$, i.e., with good $j$ needed by buyer $i$, required pairs.
Unless stated otherwise, sums and ratios involving buyer $i$ and good $j$ use only required pairs, and we let $x_{ij} = d_{ij} = 0$ for the other pairs.
We first show that every limit point of $S$ is a vector of equilibrium prices of the Fisher market.
We then show that the path of the bids has finite length, so the bids converge, and we determine on which goods the limiting spending is positive.
Finally, we bound the rate of convergence when the spending on some goods tends to zero.

\paragraph{Best responses and a potential.}
Suppose that the other buyers spend a positive amount on every good that buyer $i$ needs.
To obtain $u$ units of service, she has to bid at least $s_{ij} d_{ij} u / (1 - d_{ij} u)$ on each required good.
The sum of these lower bounds increases continuously from zero to infinity as $u$ increases from zero to $\bar u_i = 1 / \max_j d_{ij}$.
Hence her best response is unique, and it exhausts her budget.
Let $u_i$ be the service that she obtains at her best response, and let $T_{ij} = d_{ij} u_i$ be the corresponding shares.
Then
\begin{equation}\label{eq:leo:flow}
 \sum_j s_{ij}\frac{T_{ij}}{1 - T_{ij}} = B_i, \qquad
 \dot x_{ij} = a_i S_j \frac{T_{ij} - p_{ij}}{1 - T_{ij}},
 \qquad p_{ij} = x_{ij}/S_j .
\end{equation}
The best responses are smooth functions of positive bids.
Since the bids are bounded by the budgets and $x_{ij}(t) \ge e^{-a_i t} x_{ij}(0)$, trajectories exist for all times.
Each optimal service $u_i$ is bounded away from zero, since a sufficiently small amount of service costs less than $B_i$ for all bids of the other buyers.
The service $U_i(x)$ that a buyer receives at her current bids can be smaller than $u_i$.

We use the potential function of Cheung, Cole, and Tao~\cite[Section~6 and Appendix~B.2]{cheung2018dynamics}, with the sign chosen such that it decreases,
\[
    F(x) = \sum_{i, j} x_{ij} \log \frac{x_{ij}}{d_{ij} S_j} .
\]
It extends continuously to profiles with zero bids if we let the corresponding terms be zero.
Its partial derivative in $x_{ij}$ is $\log(p_{ij} / d_{ij})$.
Subtracting $\log u_i$ from all derivatives for buyer $i$ does not change $\dot F$, since her total spending is constant.
Thus
\begin{equation}\label{eq:leo:decrease}
 -\dot F = \sum_{ij} \frac{a_i S_j}{1 - T_{ij}}
       (p_{ij} - T_{ij})(\log p_{ij} - \log T_{ij})
 \ge \amin D, \qquad D = \sum_{ij} S_j(p_{ij} - T_{ij})^2 .
\end{equation}
The inequality holds because $(p - T)(\log p - \log T) \ge (p - T)^2$ for $p, T \in (0, 1]$ and $1 - T_{ij} \le 1$.

\paragraph{Limiting prices and service levels.}
In the corresponding Fisher market, the vector $u^*$ of equilibrium utilities is the unique maximizer of
\begin{equation}\label{eq:leo:fisher}
    \sum_i B_i \log v_i
    \quad\text{over } v_i > 0 \text{ with } \sum_i d_{ij}v_i \le 1 \text{ for each } j .
\end{equation}
Indeed, at prices $P$ one unit of service costs buyer $i$ the amount $\sum_j d_{ij} P_j$.
If $P_j$ is the multiplier of the constraint for good $j$ in \eqref{eq:leo:fisher}, the optimality conditions say that each buyer spends her budget at this unit cost and that every good with a positive price is fully used.
These are exactly the conditions for an equilibrium of the Fisher market.
The maximizer is unique by strict concavity, even if the equilibrium prices are not unique.

We cannot yet pass to the limit in \eqref{eq:leo:flow}, since some goods may lose all spending.
Instead, consider the minimum of $\sum_{i, j} S_j (p_{ij} - d_{ij} v_i)^2$ over all $v$ with $0 \le v_i \le \bar u_i$.
It is a continuous function of the bids, since each term extends by zero to $S_j = 0$.
It is at most $D$, so its integral over time is finite by \eqref{eq:leo:decrease}.
Since the velocities are bounded, it is uniformly continuous in time, so it tends to zero.
At every limit point, we therefore have $p_{ij} = d_{ij} v_i$ on all goods with $S_j > 0$ for some $v$, and the budgets give
\[
    v_i = B_i \Big/ \sum_j d_{ij} S_j .
\]
This ratio is a continuous function of the profile, since its denominator is at least $B_i \min_{j \in J_i} d_{ij}$.
Its values at a limit point depend only on the set of goods with $S_j > 0$.
Indeed, the vector $v$ is the solution of \eqref{eq:leo:fisher} with only the constraints for these goods, and the $S_j$ are the multipliers.
Since there are finitely many sets of goods, the vector $v$ takes only finitely many values on the limit set.
The limit set is connected, so $v$ is constant on it by continuity, and the ratios converge to a single vector, which we also denote by $v$.

We next show that $u_i(t) \to v_i$.
By \eqref{eq:leo:flow}, $u_i$ is the service $u$ at which the cost $\sum_j s_{ij} d_{ij} u / (1 - d_{ij} u)$ equals $B_i$.
Consider a sequence of times along which the bids converge to a limiting profile.
At this profile, every good with positive spending is needed by at least two buyers, whose shares $d_{ij} v_i$ are positive, so every share on it is strictly below one.
On such a good, the term of good $j$ in the cost of service $u$ increases in $u$ and equals $d_{ij} v_i S_j = x_{ij}$ at $u = v_i$.
Goods with zero spending contribute zero for every $u < \bar u_i$.
Let $0 \le u < v_i$.
At the limiting profile, the cost of service $u$ is less than $\sum_j x_{ij} = B_i$.
Thus along the sequence the cost is eventually below $B_i$, so eventually $u_i > u$.
If $v_i < \bar u_i$, the same argument shows for each $u \in (v_i, \bar u_i)$ that eventually $u_i < u$.
If $v_i = \bar u_i$, we use that $u_i \le \bar u_i$ at all times.
Thus $u_i \to v_i$ along every such sequence, and hence along the whole trajectory.

Let $q_{ij} = d_{ij} v_i$ and $Q_j = \sum_i q_{ij}$.
We show that $v = u^*$.
Suppose that $Q_j > 1$ for some good $j$.
Then there are numbers $0 < l_i < q_{ij}$ with $\sum_i l_i > 1$.
Eventually $T_{ij} \ge l_i$, so by \eqref{eq:leo:flow}
\[
    \ddt \sum_i \frac{(1 - l_i) x_{ij}}{a_i} \ge S_j \Big(\sum_i l_i - 1\Big) .
\]
The sum on the left is bounded above and below by positive constants times $S_j$.
Hence it would grow exponentially, although the budgets are bounded.
Thus $Q_j \le 1$ for every good, so $v$ satisfies the optimality conditions of \eqref{eq:leo:fisher} with all its constraints, and $v = u^*$.
In particular, $q_{ij} < 1$ for every required pair, and $D \to 0$.

Let $q$ be the matrix with the entries $q_{ij}$, and let $B$ be the vector of budgets.
The set of equilibrium price vectors of the Fisher market is the nonempty polytope
\[
    \mathcal P = \{P \ge 0 : q P = B, \ P_j = 0 \text{ whenever } Q_j < 1\} ,
\]
and every limit point of $S$ lies in $\mathcal P$.
If $P \in \mathcal P$ is strictly positive, then the bids $q_{ij} P_j$ form a Nash equilibrium by \eqref{eq:leo:flow}.
Conversely, all required pairs have positive bids at a Nash equilibrium, since positive bids secure positive service.
Applying \eqref{eq:leo:flow} at this equilibrium shows that the spending on the goods is a strictly positive vector in $\mathcal P$.

\paragraph{Convergence of bids.}
Let $e_i = u_i/u_i^*-1$ be the relative error in buyer $i$'s optimal service, let $z_{ij} = p_{ij} - T_{ij}$ be the difference between her current and her optimal share, and let $\eta = \|e\| + \sqrt D$.
The estimates below hold for all sufficiently large times, with constants that can depend on the market, the initial bids, and the speeds.
We write $C$ for a positive constant that may change from line to line.
Since $q_{ij} < 1$, the denominators $1 - T_{ij}$ are now bounded away from zero, and \eqref{eq:leo:flow} gives $\|\dot x\| \le C \sqrt D$.
The excess of the potential over its limit satisfies
\[
 E = F - \sum_i B_i \log u_i^*
   = \sum_{ij} S_j p_{ij}\log(p_{ij}/q_{ij})
   \asymp \sum_j S_j\left(1 - Q_j + \sum_i(p_{ij} - q_{ij})^2\right).
\]
Here $\asymp$ means that each side is at most a constant times the other.
This holds since $p \log(p / q) - p + q$ is bounded above and below by positive constants times $(p - q)^2$ for $p \in [0, 1]$ and fixed $q > 0$.
We call a good \emph{tight} if $Q_j = 1$.
For every other good, $\sum_i z_{ij} \to 1 - Q_j > 0$, so $S_j = O(D)$.
Consequently, $E \le C \eta^2$.
Conversely, $\sum_j S_j z_{ij} / (1 - T_{ij}) = 0$, since buyer $i$'s total spending is constant.
Hence $e_i$ is a weighted average of the numbers $(p_{ij} - q_{ij}) / q_{ij}$ with the weights $S_j q_{ij} / (1 - T_{ij})$, whose sum is bounded below.
It follows that $\|e\|^2 \le C E$ and then $D \le C E$.

We need a price vector $P \in \mathcal P$ that is close to $S$ even on goods with little spending.
We claim that there is a $P \in \mathcal P$ with
\begin{equation}\label{eq:leo:near}
 \|P - S\| \le C\eta, \qquad
 \sum_j \frac{(P_j - S_j)^2}{S_j} \le C\eta .
\end{equation}
If $\eta = 0$, this is immediate.
Otherwise, let $S'$ be the vector that agrees with $S$ on all tight goods with $S_j \ge \eta$ and is zero on all other goods.
Then $\|S - S'\| = O(\eta)$, and since $\|B - q S\| = O(\eta)$, we also have $\|B - q S'\| = O(\eta)$.
Let $\mathcal K$ be the set of goods on which $S'$ is positive.
If the same set $\mathcal K$ occurs at arbitrarily late times, then by passing to a limit we find a vector in $\mathcal P$ that is zero outside $\mathcal K$.
We only have to consider such sets, and there are finitely many of them.

We show that for each of these sets $\mathcal K$, the distance of a nonnegative vector $y$ that is zero outside $\mathcal K$ to the set of vectors in $\mathcal P$ that are zero outside $\mathcal K$ is at most a constant times $\|B - q y\|$.
Suppose that this fails.
Then there are such vectors $y^k$ whose nearest points $P^k$ in this set satisfy
\[
    \frac{\|y^k - P^k\|}{\|B - q y^k\|} \longrightarrow \infty .
\]
We pass to a subsequence along which the vectors $P^k$ have the same zero coordinates and $(y^k - P^k) / \|y^k - P^k\|$ converges to a vector $h$.
Then $q h = 0$, and $h$ is nonnegative on the zero coordinates of the $P^k$ and zero outside $\mathcal K$.
Thus from each $P^k$ we can move a small distance in the direction $h$ within the set.
Since $P^k$ is the nearest point to $y^k$, the inner product of $h$ with $y^k - P^k$ is at most zero, which contradicts $\|h\| = 1$ in the limit.

Applying this bound to $S'$ proves the first bound in \eqref{eq:leo:near} for a vector $P$ that is zero outside $\mathcal K$.
For the second bound, we use $S_j \ge \eta$ for the goods in $\mathcal K$, and for the other goods the terms are $S_j$ and sum to $O(\eta)$.

Let $w_j = \sum_i q_{ij} e_i$, so $w_j = -\sum_i z_{ij}$ on every tight good.
Since $B = q P$ and the bids of each buyer sum to her budget, we have
\[
  \sum_{ij} S_j q_{ij}e_i^2
   = \sum_j(P_j - S_j)w_j - \sum_{ij} S_j z_{ij}e_i .
\]
On the tight goods, the first sum is $O(\sqrt{\eta D})$ by the Cauchy--Schwarz inequality and \eqref{eq:leo:near}.
The other goods contribute $O(D \eta)$.
The last sum is $O(\eta\sqrt D)$.
Since $\sum_j S_j q_{ij} \to B_i > 0$, this gives $\eta^2 \le C\sqrt{\eta D}$ and hence
\[
   -\dot E \ge \amin D \ge c E^{3/2}
\]
for a constant $c > 0$.
Therefore $E = O(t^{-2})$.
Moreover, $-\ddt E^{1/4} \ge c' \sqrt D$ whenever $E > 0$, since $\sqrt D \ge c'' E^{3/4}$.
If $E = 0$ at some time, the bids stay constant from then on.
Since $\|\dot x\| \le C \sqrt D$, the path has finite length, and the bids converge to a profile $x_{ij}^\infty = q_{ij} S_j^\infty$.

\paragraph{Goods with positive limiting spending.}
We show that $S_j^\infty > 0$ if some $P \in \mathcal P$ has $P_j > 0$.
If a bid tends to zero, its logarithm tends to $-\infty$.
It therefore suffices to bound from below a weighted sum, with positive weights, of the logarithms of the bids on the goods with $P_j > 0$.
For a tight good, omit $j$ on the right side and let $L_j = \sum_i q_i (1 - q_i) \log(x_i) / a_i$.
By \eqref{eq:leo:flow} and the Cauchy--Schwarz inequality,
\begin{align*}
 \dot L_j
 &= \sum_i \frac{q_i(1 - q_i)T_i}{p_i(1 - T_i)}
                    - \sum_i \frac{q_i(1 - q_i)}{1 - T_i} \\
 &\ge \left(\sum_i\sqrt{\frac{q_i(1 - q_i)T_i}{1 - T_i}}\right)^2
                    - \sum_i \frac{q_i(1 - q_i)}{1 - T_i}
 \ge w_j - C\|e\|^2 .
\end{align*}
The last inequality holds since the expression before it is zero at $T = q$ and its derivative in each $T_i$ is one there.
For any $P \in \mathcal P$, the terms $w_j$ in this estimate, weighted by the prices $P_j$, sum to $\sum_j P_j w_j = \sum_i B_i e_i$.
To bound the weighted sum of logarithms from below, we express this first-order term as the derivative of a bounded quantity up to an integrable error.
Let $A = \sum_{ij}(1 - q_{ij})x_{ij}/a_i$.
Using \eqref{eq:leo:flow} again,
\[
 \dot A = \sum_j S_j \left(\sum_i T_{ij} - 1\right)
                 + O(\|e\|\sqrt D) = \sum_i B_i e_i + O(E),
\]
since $\|B - qS\| = O(\eta)$ and spending on goods with $Q_j < 1$ is $O(D)$.
Consequently $\ddt(\sum_{j:Q_j = 1} P_j L_j - A) \ge -C E$.
Since $E$ is integrable and $A$ is bounded, the sum $\sum_{j:Q_j = 1} P_j L_j$ is bounded below.
Each $L_j$ is bounded above, so no bid on a good with $P_j > 0$ can vanish.
Suppose now that a Nash equilibrium exists.
Then every $S_j$ is bounded away from zero for all sufficiently large times, and the second bound in \eqref{eq:leo:near} improves to $C \eta^2$.
The calculation that gave $\eta^2 \le C \sqrt{\eta D}$ now gives $\eta^2 \le C \eta \sqrt D$, and hence $E \le C D$.
By \eqref{eq:leo:decrease}, $E$ decays exponentially.
So does the distance to the limit, since the remaining length of the path is at most a constant times $E^{1/4}$.
All bids on required pairs have positive limits, so the service that a buyer receives is locally Lipschitz continuous in the bids.
The optimal service is smooth there by \eqref{eq:leo:flow} and the implicit function theorem.
The two agree at the equilibrium, so the Nash gap also decays exponentially.

\paragraph{The rate when no Nash equilibrium exists.}
If the spending on some goods tends to zero, the bound on the remaining length of the path only gives $O(t^{-1/2})$ for the distance to the limit.
Since $\eta = O(1/t)$, the distance from $S$ to $\mathcal P$ is already $O(1/t)$ by \eqref{eq:leo:near}.
We still need to bound the change in $S$ in directions parallel to $\mathcal P$.
Let $\mathcal J = \{j:S_j^\infty > 0\}$ be the set of goods with positive limiting spending, and let $K$ be the kernel of the submatrix of $q$ with the columns in $\mathcal J$.
As shown above, $S_j^\infty > 0$ if some $P \in \mathcal P$ has $P_j > 0$, so every vector in $\mathcal P$ is zero outside $\mathcal J$.
Hence \eqref{eq:leo:near} gives $S_j = O(1/t)$ for $j \notin \mathcal J$ and $(S_j - S_j^\infty)_{j \in \mathcal J} = k + O(1/t)$ for some $k \in K$.
For $j \in \mathcal J$ we have $p_{ij} - q_{ij} = O(\sqrt E)$.
Taylor expansion of the equality for $\dot L_j$ gives $\dot L_j = w_j + O(E)$, since the partial derivatives with respect to the $p_i$ are all $-1$ at $p = T = q$ and $\sum_i(p_i - q_i) = 0$.
For any unit vector $\xi \in K$, we have $\sum_{j \in \mathcal J}\xi_j w_j = \sum_i e_i\sum_{j \in \mathcal J}q_{ij}\xi_j = 0$.
Integrating to infinity and using $x_{ij} = p_{ij}S_j$ therefore gives
\[
 \left|\sum_{j \in \mathcal J} \xi_j c_j \log(S_j/S_j^\infty)\right| \le C/t, \qquad
    c_j = \sum_i q_{ij}(1 - q_{ij})/a_i >0 .
\]
If $k \ne 0$, we take $\xi = k / \|k\|$.
By the mean value theorem, each logarithm is $k_j + O(1/t)$ times a factor that is bounded above and away from zero.
Thus $\|k\| = O(1/t)$, so the distance to the limit is $O(1/t)$.

The following example shows that this order is sharp.
Consider two buyers with budgets $1 / 2$ who need both goods, with $(d_{11}, d_{21}) = (1 / 2, 1 / 2)$ and $(d_{12}, d_{22}) = (3 / 4, 1 / 4)$.
Then $u^* = (1, 1)$, and the only equilibrium price vector is $(1, 0)$.
Let $S$ be the total spending on the second good, so each bid on the first good lies in $[1 / 2 - S, 1 / 2]$.
The equations for $u_i$ in \eqref{eq:leo:flow} have positive derivatives in $u_i$ at the limit, so $e = O(S)$.
On the second good, $Y = \sum_i (1 - q_{i2}) x_{i2} / a_i$ is bounded above and below by constants times $S$, and $\dot Y = O(S^2)$ since $\sum_i q_{i2} = 1$.
Integrating $\dot Y \ge -C Y^2$ shows that $S$ decays no faster than $1 / t$.

\paragraph{The Nash gap when no Nash equilibrium exists.}
On the goods with positive limiting spending, we already know that $p_{ij} \to q_{ij}$.
We now show that the shares also converge on a good on which the spending tends to zero.
We omit the index $j$ of this good and write
\[
 \ddt\log x_i = r_i(p_i, T_i),\qquad
 r_i(p, T) = \frac{a_i(T - p)}{p(1 - T)} .
\]
There is a probability vector $\pi$ with $\pi_i \ge q_i$ such that $r_i(\pi_i, q_i)$ takes a common value $\sigma \le 0$.
Indeed, solving $r_i(\pi_i, q_i) = \sigma$ gives $\pi_i = a_i q_i / (a_i + \sigma (1 - q_i))$.
At $\sigma = 0$ the sum of these numbers is $Q_j \le 1$, and as $\sigma$ decreases, it increases to infinity before any denominator becomes negative.

Let $H$ be the difference between the largest and the smallest of the numbers $\log(x_i / \pi_i)$, which is also the difference between the largest and the smallest of the numbers $\log(p_i / \pi_i)$.
The largest of the latter numbers is nonnegative and the smallest is nonpositive, since both $p$ and $\pi$ sum to one.
The derivative of $r_i(p, T_i)$ with respect to $\log p$ is $-a_i T_i / [p (1 - T_i)]$, which is at most $-c$ for some $c > 0$ and all $0 < p \le 1$ at sufficiently large times.
Moreover, $r_i(\pi_i, T_i) = \sigma + O(1/t)$ since $\|e\| = O(1/t)$.
We compare $r_i(p_i, T_i)$ with $r_i(\pi_i, T_i)$ for the buyers who attain the maximum and the minimum.
Subtracting the two growth rates, we obtain
\[
    D^+ H \le -c H + C / t .
\]
Hence $H = O(1/t)$, so $p_i = \pi_i + O(1/t)$.

On each good with positive limiting spending, we have $p_{ij} = q_{ij} + O(1/t)$, and on each other good, the limiting shares satisfy $\pi_i \ge q_{ij}$.
Every buyer spends on at least one good with positive limiting spending, so the minimum in \eqref{eq:leontief} is $u_i^* + O(1/t)$.
The optimal service $u_i$ satisfies the same bound.
Thus the utilities along the trajectory converge to those in the equilibrium of the Fisher market, and the Nash gap along the trajectory is $O(1/t)$, even though the limiting profile is not a Nash equilibrium.
\end{proof}

\section{Lottery Blotto and Trading Post with Linear Valuations}\label{app:further:blotto}

This section contains the proofs for \cref{sec:further:blotto}, in the language of Lottery Blotto.
As in \cref{sec:model:blotto}, $s_{ij}$ denotes the total expenditure of player $i$'s opponents on battlefield $j$, and the total budget is one unless we specify the budgets.
We use \cref{lem:blotto:limits} throughout.
It says that along every trajectory that we consider and at all its limit points, at least two players spend positive amounts on each battlefield.

\subsection{Proof of Corollary~\ref{cor:two}}\label{app:cor:two:proof}
\begin{proof}
We describe each player's action by her expenditure on the first battlefield.
A player has no best response if her opponent spends nothing on one of the battlefields.
The proof of \cref{lem:blotto:limits} extends her best response continuously to these actions of the opponent.
The proof of \cref{thm:plane} uses only that the best responses are continuous functions between compact intervals.
Hence every trajectory of the extended dynamics converges.
If both players initially spend positive amounts on both battlefields, this remains true at all finite times, so the extended dynamics agree with the original ones.
By \cref{lem:blotto:limits}, the limit is a Nash equilibrium at which both players spend positive amounts on both battlefields.
\end{proof}

\subsection{Equilibrium Selection in Lottery Blotto}\label{app:selection}
We prove the claims about the example in \cref{sec:inv:equal}, in which both budgets are one, the values are $(6, 1)$ and $(1, 6)$, and both players initially spend half their budgets on each battlefield.
Let $x$ and $y$ be the expenditures of the two players on the first battlefield.

\paragraph{Equilibria.}
If the opponent spends positive amounts on both battlefields, the best responses are
\[
    f(y) = \frac{2 \sqrt{6 y}}{\sqrt{6 y} + \sqrt{1 - y}} - y, \qquad
    g(x) = 1 - f(1 - x) .
\]
Indeed, the first-order condition of the first player is $6 y / (x + y)^2 = (1 - y) / (2 - x - y)^2$, and the second formula follows by symmetry.
The solution $x = f(y)$ of this equation is positive since $6 (2 - y)^2 > y (1 - y)$, and it is less than one since $(1 + y)^2 - 6 y (1 - y) = 1 - 4 y + 7 y^2 > 0$, so it is the best response.
If the opponent spends nothing on a battlefield, there is no best response, since every positive expenditure on this battlefield can be reduced profitably, and zero expenditure can be improved by spending a tiny amount.
Hence all Nash equilibria are interior.
Let $t = x + y$ and $z = t / (2 - t)$.
The two first-order conditions require
\[
    x = \frac{6 z^2}{1 + 6 z^2}, \qquad y = \frac{z^2}{6 + z^2} .
\]
Substituting these expressions into $x + y = 2 z / (1 + z)$ and canceling positive factors gives $(1 - z) (3 z - 4) (4 z - 3) = 0$.
The three roots give the three equilibria in \cref{sec:inv:equal}.
At the middle equilibrium $(6/7, 1/7)$, we have $f'(1/7) = g'(6/7) = 25/24$, so the product of the two slopes exceeds one and the linearization is a saddle for all speeds.
At either of the other two equilibria, the two slopes are $17/8$ and $7/18$ in some order, with product $119/144 < 1$, so both are locally attracting for all speeds.

\paragraph{An invariant rectangle.}
On $0 < y \le 1/2$, the function $f$ is strictly concave, since the derivative of $f(y) + y$ is
\[
    \frac{\sqrt 6}{\sqrt{y (1 - y)}\, (\sqrt{6 y} + \sqrt{1 - y})^2} ,
\]
whose denominator is increasing there.
On $[1/25, 1/2]$ we have $1/2 < f(y) < 24/25$.
The lower bound follows by concavity from $f(1/25) = 47/75$ and $f(1/2) > 6/7$.
For the upper bound, the tangent of $f$ at $2/5$ has height $14/15$ and slope $-2/27$, and it equals $24/25$ at $1/25$.
By symmetry, the rectangle $[1/2, 24/25] \times [1/25, 1/2]$, which contains the initial profile, is invariant.

\paragraph{Leaving the middle equilibrium.}
Let $c = 6/7$ and $d = 1/7$ be the coordinates of the middle equilibrium, and let $H(w) = f(d + w) - c$.
For $0 < w \le 1/2 - d$, strict concavity and the values at the endpoints imply $H(w) > 0$, and $H'(0) = 25/24$.
While $r = c - x$ and $q = y - d$ are nonnegative, the dynamics are
\[
    \dot r = -a_1 [r + H(q)], \qquad \dot q = -a_2 [q + H(r)] .
\]
Initially $r = q = 5/14$.
When the speeds are equal, $r = q$ remains true, and both decay to zero, so the trajectory converges to the middle equilibrium.

Suppose now that $a_1 > a_2$.
When $q = r > 0$, the derivative of $q - r$ is $(a_1 - a_2) (r + H(r)) > 0$.
Hence $q - r$ becomes positive immediately and stays positive as long as $q$ and $r$ are both positive.
If both remained positive forever, they would tend to zero exponentially, since $\dot r \le -a_1 r$ and $\dot q \le -a_2 q$.
However,
\[
    \dot q - \dot r = (a_1 - a_2) (r + H(q)) + a_2 [H(q) - H(r) - (q - r)] ,
\]
which is eventually positive, since $H' > 1$ near zero.
This contradicts $q - r \to 0$, so $r$ or $q$ vanishes at some time.
They cannot vanish at the same time, since the trajectory is unique near the middle equilibrium and so cannot reach it in finite time.
Since $q > r$ until then, $r$ vanishes first, and hence $x$ exceeds $c$ at some time while $y > d$.

\paragraph{Reaching the upper equilibrium.}
For every small enough $\epsilon > 0$, the part of the invariant rectangle with $x \ge c + \epsilon$ and $y \ge d + \epsilon$ is invariant.
Indeed, $f(y) > c + \epsilon$ for $d + \epsilon \le y \le 1/2$ by concavity and the values at the endpoints.
Also, $g(x) > d + \epsilon$ for $c + \epsilon \le x \le 24/25$, since $f$ is increasing on $[1/25, d]$ and $g'(c) > 1$.
Shortly after the time at which $x$ exceeds $c$, both $x > c$ and $y > d$, and we choose $\epsilon$ such that the trajectory is in this smaller rectangle at that time.
The only equilibrium in this rectangle is the one with $x = 32/35$ and $y = 8/35$, so by \cref{thm:plane} the trajectory converges to it.
If $a_1 < a_2$, interchanging the players and the battlefields shows that the trajectory converges to the equilibrium with $x = 27/35$ and $y = 3/35$.

\subsection{Proof of Theorem~\ref{thm:equal}}\label{app:thm:equal:proof}

A player's action is determined by her expenditure on the first battlefield.
We consider one player at a time and usually omit her index.
Let $d$ be her budget and $m = 1 - d$ the total budget of her opponents.
Let $x$ be her expenditure on the first battlefield, $S$ the total spending there, and $s = S - x$ the spending of her opponents.
A bar denotes the corresponding quantities for the second battlefield, i.e., $\bar x = d - x$, $\bar S = 1 - S$, and $\bar s = m - s$.
Finally, let $w = v_{i1} / v_{i2}$ be her relative value for the first battlefield.

For given $s$ with $0 < s < m$, she maximizes $w x / (s + x) + \bar x / (\bar s + \bar x)$ over $0 \le x \le d$.
Her marginal utilities on the two battlefields are equal if the total $T$ on the first battlefield satisfies $T / (1 - T) = \sqrt{w s / \bar s}$.
With $[y]_{[l, u]} = \min\{\max\{y, l\}, u\}$, the total after her best response $b$ and her displacement $v$ toward this response are therefore
\[
    T(s) = \left[\frac{\sqrt{w s}}{\sqrt{w s} + \sqrt{\bar s}}\right]_{[s, s + d]} ,
    \qquad b(s) = T(s) - s , \qquad v(S, x) = T(s) - S = b(s) - x .
\]
We call her best response \emph{interior} if the expression in brackets lies strictly between $s$ and $s + d$.
It is a \emph{strict corner} if this expression lies outside $[s, s + d]$, and then $T'(s) = 1$.
If the expression equals $s$ or $s + d$, the player is indifferent at the margin about starting to spend on one of the battlefields, and we call her best response a \emph{weak corner}.
At an interior best response,
\begin{equation}\label{eq:two:slopes}
    T'(s) = \frac{m T(s) (1 - T(s))}{2 s \bar s} > \frac12 .
\end{equation}
The bound holds since for fixed $s$, the minimum of $T (1 - T)$ over $T \in [s, s + d]$ is attained at an endpoint, and $m (1 - s) > \bar s$ and $m (s + d) > s$.

At every equilibrium and every limit point, at least two players spend on each battlefield.
By compactness, $s$ and $\bar s$ are therefore bounded away from zero on the limit set, even if a player's own expenditure on a battlefield is zero.

\subsubsection{Uniqueness and Local Stability}

\begin{proof}[Proof of part~(ii) and of uniqueness in part~(i)]
We write the equilibrium conditions as a single equation for the total spending on the first battlefield.
We then show that under the condition on the budgets, the left side of this equation is decreasing at each of its zeros.

\paragraph{An equation for the total spending.}
Suppose that the total spending on the first battlefield is $q \in (0, 1)$, and let $\bar q = 1 - q$.
Comparing the marginal utilities of player $i$, we see that her expenditure is a best response if and only if it equals
\[
    H_i(q) = \left[q - \frac{(1 - d_i) q^2}{q^2 + w_i \bar q^2}\right]_{[0, d_i]} .
\]
Since $H_i(q) < q$ and $d_i - H_i(q) < \bar q$, her opponents then spend positive amounts on both battlefields.
Hence the equilibria correspond to the zeros of $\sum_i H_i(q) - q$ in $(0, 1)$.
This function is positive near $q = 0$, since $H_i(q) = q - O(q^2)$, and by symmetry it is negative near $q = 1$.

Consider one of its zeros, and let $k_i$ be the slope of player $i$'s best response at the corresponding equilibrium.
We let $k_i = 0$ at a strict corner, and at a weak corner we use the one-sided derivative of the interior formula.
For an interior best response, we have $T = q$, so \eqref{eq:two:slopes} gives
\[
    1 + k_i = \frac{q \bar q}{2} \Big(\frac{1}{s_i} + \frac{1}{\bar s_i}\Big) , \qquad
    H_i'(q) = \frac{k_i}{1 + k_i} ,
\]
where the second identity follows by differentiating $T_i(q - H_i(q)) = q$.
At a weak corner, the two one-sided derivatives of $H_i$ are $k_i / (1 + k_i)$ and zero, and at a strict corner, $H_i' = 0$.
The first identity shows that $k_i$ can be positive only if $s_i < q / 2$ or $\bar s_i < \bar q / 2$, i.e., if player $i$ spends more than all her opponents together on one of the battlefields.
Thus at most two of the slopes are positive.

\paragraph{The product of two positive slopes.}
Suppose that \eqref{eq:fields:budget} holds and that two slopes are positive.
We number these two players such that player~1 spends more than $q / 2$ on the first battlefield and player~2 spends more than $\bar q / 2$ on the second.
Interchanging the battlefields if necessary, we can assume that $d_1 \ge d_2$.
We claim that
\begin{equation}\label{eq:fields:product}
    k_1 k_2 \le \frac12 .
\end{equation}
Let $\delta = 1 - d_1 - d_2 - d_1 d_2$, which is nonnegative by \eqref{eq:fields:budget}, and let $y_1$ and $y_2$ be the expenditures of the two players on the second battlefield.
Then
\[
    s_1 = q - d_1 + y_1 , \qquad \bar s_1 = \bar q - y_1 , \qquad
    s_2 = q - d_2 + y_2 , \qquad \bar s_2 = \bar q - y_2 .
\]

We first bound $k_2$ and show that $q > d_1$.
If $\bar q \le d_2$, then $q \ge 1 - d_2 > d_1$, since $\delta \ge 0$.
Suppose now that $\bar q > d_2$.
For fixed $q$, the slope $k_2$ is a convex function of $y_2 \in [\bar q / 2, d_2]$ by the formula for $1 + k_i$ above.
It is at most zero at $y_2 = \bar q / 2$, since $d_2 < 1 / 2$.
Since it is positive at the equilibrium, it is at most its value at $y_2 = d_2$, i.e.,
\begin{equation}\label{eq:fields:second}
    0 < k_2 \le \frac{(1 - d_2) \bar q}{2 (\bar q - d_2)} - 1 .
\end{equation}
Hence $\bar q < 2 d_2 / (1 + d_2) \le 1 - d_1$, where the second inequality is equivalent to $\delta \ge 0$, and again $q > d_1$.

If no budget exceeds $1 / 3$, two positive slopes are impossible.
Indeed, in both cases above we then have $\bar q < 1 / 2$, and the same argument for player~1 gives $q < 1 / 2$, which is a contradiction.

To prove \eqref{eq:fields:product} in general, we fix $q$ and $y_2$ and vary $y_1$.
The slope $k_1$ is a convex function of $y_1 \in [0, \bar q - y_2]$, since $s_1$ and $\bar s_1$ are positive on this interval.
Hence it suffices to bound $k_1 k_2$ at the two endpoints of this interval, even if they do not correspond to equilibria.

At $y_1 = 0$, we have $k_1 = (1 - d_1) q / (2 (q - d_1)) - 1$.
If this is positive, then $q < 2 d_1 / (1 + d_1) \le 1 - d_2$, so $\bar q > d_2$ and \eqref{eq:fields:second} holds.
Let $z = q - d_1$ and $\bar z = \bar q - d_2$, so $z + \bar z = 1 - d_1 - d_2$.
A direct calculation gives
\[
    4 k_1 k_2 \le \frac{[(1 + d_1) \bar z - \delta] [(1 + d_2) z - \delta]}{z \bar z}
    \le (1 + d_1) (1 + d_2) = 2 - \delta \le 2 .
\]

At $y_1 = \bar q - y_2$, we have $0 < y_1 < y_2$, since $\bar s_2 > 0$ and $y_2 > \bar q / 2$.
Since $\delta \ge 0$ and $y_2 \le d_2$, we have $1 - d_1 \ge 2 d_2 / (1 + d_2) \ge 2 y_2 / (1 + y_2)$.
Moreover, $q = 1 - y_1 - y_2 \le 1 - 2 y_1 \le 1 - y_1 / (1 - d_2)$.
These bounds give
\begin{align*}
    k_1 &= \frac{(1 - d_1) q \bar q}{2 y_2 (1 - d_1 - y_2)} - 1
        \le \frac{q \bar q}{y_2 (1 - y_2)} - 1
        = \frac{y_1 (1 - 2 y_2 - y_1)}{y_2 (1 - y_2)} \le \frac{y_1}{y_2} , \\
    k_2 &= \frac{(1 - d_2) q \bar q}{2 y_1 (1 - d_2 - y_1)} - 1
        \le \frac{\bar q}{2 y_1} - 1 = \frac{y_2 - y_1}{2 y_1} .
\end{align*}
Hence $k_1 k_2 < 1 / 2$, which proves \eqref{eq:fields:product}.

\paragraph{Uniqueness and local stability.}
If one slope $k_i$ is positive, then $k_i / (1 + k_i) < 1$.
If two slopes are positive, then $k_1 / (1 + k_1) + k_2 / (1 + k_2) < 1$, since this is equivalent to $k_1 k_2 < 1$.
Hence at every zero of $\sum_i H_i(q) - q$, both one-sided derivatives are negative.
Such a function has only one zero, so the equilibrium is unique.
In \cref{app:rates:fields}, we use \eqref{eq:fields:product} to show that it is locally exponentially stable for all positive speeds.

\paragraph{The condition on the budgets is necessary.}
Let $d_1$ and $d_2$ now be the two largest budgets, and suppose that $d_1 + d_2 + d_1 d_2 > 1$.
We construct an equilibrium at which $k_1 k_2 > 1$.
For small $\epsilon > 0$, let the first two players spend $d_1 - \epsilon$ and $\epsilon$ on the first battlefield, and let the others spend nothing there.
Then $q = d_1$.
For $w_i = (q / \bar q)^2 \bar s_i / s_i$, the expenditures of the first two players are interior best responses.
We choose the relative values $w_i$ of the other players so small that spending nothing on the first battlefield is a strict corner for them.
As $\epsilon \downarrow 0$, we have $s_1 = \epsilon \to 0$ and hence $k_1 \to \infty$, whereas
\[
    1 + k_2 \longrightarrow \frac{(1 - d_1) (1 - d_2)}{2 (1 - d_1 - d_2)} > 1
\]
if $d_1 + d_2 < 1$, and $k_2 \to \infty$ if $d_1 + d_2 = 1$.
Thus $k_1 k_2 > 1$ if $\epsilon$ is sufficiently small.

If only the first two players change their expenditures, the linearization at this equilibrium has the determinant $a_1 a_2 (1 - k_1 k_2) < 0$, so the equilibrium is unstable for all speeds.
Moreover, $\sum_i H_i(q) - q$ has a positive derivative at this zero.
Since the function is positive near $q = 0$ and negative near $q = 1$, it has another zero on each side.
This proves part~(ii).
\end{proof}

\subsubsection{Convergence When No Budget Exceeds One-Third}

\begin{proof}[Proof of part~(i)]
Suppose that $d_i \le 1 / 3$ for every player.
By the first part of the proof, the equilibrium is unique, so it remains to show that every limit point is an equilibrium.
As in \cref{sec:inv:slopes}, we measure how far each player wants to move by an integral of her displacement along a path, and we show that a weighted sum of these integrals decreases.
The difference is that we choose the direction of the path depending on how the spending is divided between the battlefields.
We first define the integrals and state the inequalities that make their sum decrease.
We then choose the paths, and finally we verify that the integrals are regular enough to be differentiated along trajectories.

We consider only profiles in the limit set.
There, a player with a nonzero velocity has $0 < x < d$.
Indeed, consider the complete trajectory through the profile.
If $x = 0$, then her expenditure has been zero at all earlier times, since positive expenditures stay positive.
Hence her best response has also been zero, so her velocity is zero.
The same argument applies to $x = d$.

We describe the construction for a player with $v > 0$, who wants to spend more on the first battlefield.
For $v < 0$, we interchange the two battlefields, i.e., we replace $(S, x, w)$ by $(1 - S, d - x, 1 / w)$, which reverses the sign of $v$.

\paragraph{The integrals.}
We will choose a positive continuous function $\rho$ with $\rho(S) = \rho(1 - S)$, which is the same for all players.
For each player, we will choose positive functions $\alpha$ and $\beta$ of $(S, x, d)$ for $0 < x < d$ that are smooth on the interiors of finitely many intervals in $S$.
Let $h = \beta / \alpha$.
Starting from $X(S) = x$, we follow the path with $X'(r) = h(r, X(r), d)$ as the total $r$ increases, until the first total $R$ with $v(R, X(R)) = 0$.
Let
\[
    E(S, x) = \int_S^R \rho(r) v(r, X(r)) \dd r ,
\]
and let $E = 0$ if $v = 0$.
In \eqref{eq:energy}, the slope of the path is $h = 2 x / S$ and $\rho(r) = r^{-2}$.

Let $z_i = a_i v_i$ be the velocity of player $i$, so $Z = \sum_i z_i = \dot S$.
We will also choose weights $p_i = p(S, x_i, d_i) \ge 0$ that sum to one over the players and do not change if we interchange the battlefields.
In \cref{sec:inv:slopes}, these weights are the players' shares of $S$.
Our goal is to show that
\begin{equation}\label{eq:fields:energy}
    -a_i \dot E_i \ge \rho (z_i Z - p_i Z^2)
\end{equation}
at almost every time with $z_i \ne 0$, with strict inequality.
The right sides sum to $\rho (Z^2 - Z^2) = 0$, so $\sum_i a_i E_i$ then decreases as long as some player moves.

Let $M = T'(s)$ and $\mu = 1 - 1 / M$, where at a weak corner we can use either one-sided derivative.
We will choose the functions such that for $v > 0$,
\begin{equation}\label{eq:fields:path}
    \beta^2 \le 4 p \alpha , \qquad
    \beta - 1 - \alpha \mu
    \ge \frac{v}{M} \Big(\alpha_S + \beta_x + \alpha \frac{\rho'}{\rho}\Big) ,
\end{equation}
and at least one of the two inequalities is strict.
Moreover, where the formulas change, $\alpha$ can only jump downward as $S$ increases.
The second inequality bounds the derivative of $E$ with respect to $x$, and the first then allows us to complete the square.

Let $Y = \partial X / \partial x$ be the derivative of the path with respect to its starting point, so $Y(S) = 1$ and $Y' = h_x Y$ along the path.
Since $v(r, X(r)) = T(r - X(r)) - r$, the derivative of $v$ along the path is $(1 - h) M - 1$, and its derivative with respect to the starting point is $-M Y$.
Since $\alpha_S + h \alpha_x + \alpha h_x = \alpha_S + \beta_x$ and $\alpha ((1 - h) M - 1) = M (\alpha \mu - \beta)$, the second inequality in \eqref{eq:fields:path} gives
\[
    \frac{\dd}{\dd r} (\rho \alpha v Y)
    = \rho Y \Big[\Big(\alpha_S + \beta_x + \alpha \frac{\rho'}{\rho}\Big) v + M (\alpha \mu - \beta)\Big]
    \le -\rho M Y .
\]
Downward jumps of $\alpha$ only improve this bound.
Integrating it from $S$ to totals close to $R$, we obtain
\[
    0 < J := \int_S^R \rho M Y \dd r \le \rho(S) \alpha(S, x, d) v(S, x) .
\]

At the end of the proof, we show that for fixed $S$, we have $E_x = -J$ for almost every $x$, and that we can differentiate $E$ along the trajectory using this derivative.
Moving the starting point along its path gives $E_S + h E_x = -\rho v$.
Hence at almost every time with $v_i \ne 0$, there is a number $L_i \in (0, \alpha_i]$ such that
\begin{align*}
    -a_i \dot E_i
    &= -a_i (E_S + h_i E_x) Z - a_i E_x (z_i - h_i Z) \\
    &= \rho [z_i Z + L_i z_i (z_i - h_i Z)] .
\end{align*}
Where $E_x$ exists, $L_i = J_i / (\rho |v_i|)$.
By the first inequality in \eqref{eq:fields:path}, $L_i h_i^2 \le \beta_i^2 / \alpha_i \le 4 p_i$, so completing the square in $z_i$ proves the inequality in \eqref{eq:fields:energy}.
It is strict if $Z = 0$, since $L_i z_i^2 > 0$, and also if the first inequality in \eqref{eq:fields:path} is strict.
Otherwise, the second inequality in \eqref{eq:fields:path} is strict on an initial segment of the path, so $L_i < \alpha_i$, and \eqref{eq:fields:energy} is again strict.

\paragraph{Convergence.}
We integrate \eqref{eq:fields:energy} over each of the open time intervals on which $v_i \ne 0$.
At an endpoint at which $v_i = 0$, the function $E_i$ tends to zero by continuity, which we also prove at the end.
Where $v_i = 0$, the right side of \eqref{eq:fields:energy} is at most zero.
Thus over any time interval, $a_i E_i$ changes by at most the integral of $-\rho (z_i Z - p_i Z^2)$.
Summing over the players shows that $\sum_i a_i E_i$ strictly decreases on every time interval on which the trajectory is not stationary.
This function is continuous on the limit set and has a maximum there.
The complete trajectory that arrives at a maximizer must have been stationary before, so the velocities at the maximizer are zero.
Hence the maximum is zero, so all velocities are zero on the limit set.
Since the equilibrium is unique, this proves part~(i).

It remains to choose the functions $\rho$, $p$, $\alpha$, and $\beta$ and to prove the regularity of $E$.
We let $\rho(S) = 1$ for $1 / 3 \le S \le 2 / 3$ and $\rho(S) = (3 \min\{S, \bar S\})^{-3/2}$ otherwise.
Where more than two-thirds of the spending is on one battlefield, $p$ is the player's share of the spending on the other one.
In between, we interpolate between the two shares.

\paragraph{Little spending on the first battlefield.}
For $S < 1 / 3$, let $p = x / S$, $\alpha = 1 / p$, and $\beta = 2$.
Then $h = 2 p$, as in \eqref{eq:energy}, and the first inequality in \eqref{eq:fields:path} is an equality.
Since $\alpha_S + \beta_x + \alpha \rho' / \rho = -\alpha / (2 S)$, the second inequality is strict at a corner, where $M = 1$ and $\mu = 0$.
At an interior best response, multiplying it by $2 M S p$ and using $S (1 - p) = s$ and $v = T - S$ shows that it is strict if $2 M s < S + T$.
By \eqref{eq:two:slopes}, this is equivalent to $T (s - m T) < S \bar s$.
This holds since $T \ge s$ implies $s - m T \le d s$, while $T < 1$, $d \le 1 / 3 \le \bar s$, and $s \le S$.

\paragraph{Little spending on the second battlefield.}
For $S > 2 / 3$, let
\[
    p = \frac{\bar x}{\bar S} , \qquad g = \frac{3 + 2 p}{5} , \qquad
    \alpha = \frac{g^2}{p} , \qquad \beta = 2 g .
\]
Then $h = 2 p / g$, and the first inequality in \eqref{eq:fields:path} is again an equality.
With $g' = 2 / 5$, a direct calculation gives
\[
    N := \bar S p \Big(\alpha_S + \beta_x + \alpha \frac{\rho'}{\rho}\Big)
    = \frac{g^2}{2} + 2 p g' (g - 1) \le \frac{g^2}{2} < 2 g - 1 ,
\]
where the last inequality holds since $3 / 5 \le g \le 1$.
At a corner, the best response is to spend everything on the first battlefield, so $v = \bar x = \bar S p$ and the second inequality in \eqref{eq:fields:path} becomes $2 g - 1 \ge N$.
Hence it is strict.

At an interior best response, let $e = v / \bar S \in (0, p]$.
Multiplying the second inequality by $p$ and using $1 / M = 1 - \mu$, we see that it is equivalent to
\[
    (g^2 - e N) (1 - \mu) \ge g^2 - p (2 g - 1) = \frac{(1 - p) (9 + 16 p)}{25} .
\]
We have $T = S + e \bar S$, $1 - T = \bar S (1 - e)$, and $\bar s = \bar S (1 - p)$, so \eqref{eq:two:slopes} gives $1 - \mu = 2 s (1 - p) / (m T (1 - e))$.
Since $N \le g^2 / 2$, the left side is at least
\[
    g^2 (1 - p) \cdot \frac{2 s}{m} \cdot \frac{1 - e / 2}{(1 - e) (S + e \bar S)}
    \ge g^2 (1 - p) \frac{2 s}{m S}
    \ge \frac32 g^2 (1 - p) .
\]
The first inequality holds since $(1 - e / 2) S - (1 - e) (S + e \bar S) = e [(1 - 3 \bar S) / 2 + e \bar S] \ge 0$.
The second holds since $s / m = 1 - \bar S (1 - p) / m \ge 1 - 3 \bar S / 2$ and $\bar S \le 1 / 3$.
The comparison is strict since $p < 1$ and $\frac32 (3 + 2 p)^2 > 9 + 16 p$.

\paragraph{Interpolating between the two shares.}
For $1 / 3 \le S \le 2 / 3$, let $u = 3 S - 1$, $z = x / d$, and $\bar z = 1 - z$, and let
\[
    P = \frac13 + (1 - 2 u) (z - S) , \qquad p = 3 d P , \qquad
    \alpha = \frac{F}{3 d z \bar z} .
\]
Here $F$ and $\beta$ are polynomials in $u$ and $z$ that we specify below, separately for $u \le 1 / 2$ and $u \ge 1 / 2$.
The player's shares of the spending on the two battlefields are $3 d z / (1 + u)$ and $3 d \bar z / (2 - u)$.
For fixed $u$, the three affine functions $z / (1 + u)$, $P$, and $\bar z / (2 - u)$ of $z$ agree at $z = S$, and the slope of $P$ lies between the slopes of the other two.
Thus $p$ is a weighted average of the two shares, with weights that depend only on $S$, so it sums to one over the players.
It does not change if we interchange the battlefields, which replaces $u$, $z$, and $S$ by $1 - u$, $\bar z$, and $\bar S$.

Let $\nu = [4 (u - z)^2 - 1] / 3$.
We choose the polynomials such that
\begin{align}
    & \beta \ge 1 , \qquad 4 P F \ge z \bar z \beta^2 , \qquad
      z (\beta - 1) \ge F_u + z \bar z \beta_z , \label{eq:fields:bern1} \\
    & z \bar z (\beta - 1) \ge \nu F , \qquad
      z \bar z (\beta - 1) \ge \nu F + (1 - \nu) \bar z (F_u + z \bar z \beta_z)
      \quad\text{if } \nu > 0 , \label{eq:fields:bern2}
\end{align}
and the second inequality in \eqref{eq:fields:bern1} is strict for $0 < z < 1$.
We now show that these inequalities imply \eqref{eq:fields:path}.
The first inequality in \eqref{eq:fields:path} is $4 P F \ge z \bar z \beta^2$, and it is strict.

For the second inequality, let $K = (F_u + z \bar z \beta_z) / z$, so $K \le \beta - 1$ by \eqref{eq:fields:bern1}.
Here $\rho' = 0$ and $\alpha_S + \beta_x = K / \bar x$.
At a corner, we have $v = \bar x$, so the inequality is $\beta - 1 \ge K$.
At an interior best response, $0 < v \le \bar x$, so it suffices to show that
\[
    \alpha \mu \le \beta - 1 , \qquad
    \alpha \mu + (1 - \mu) K \le \beta - 1 .
\]
Since $p \le 1$, we have $\alpha \ge p \alpha \ge \beta^2 / 4 \ge \beta - 1 \ge K$.
Hence both inequalities hold if $\mu \le 0$, and both left sides are nondecreasing in $\mu$.

Suppose now that $\mu > 0$.
Since $T (1 - T) \le 1 / 4$, \eqref{eq:two:slopes} gives $\mu \le \hat \mu(d)$, where
\[
    \hat \mu(d) = 1 - \frac{8 s \bar s}{m} .
\]
It therefore suffices to prove the two inequalities for $\mu = \hat \mu(d) > 0$.
We fix $u$ and $z$ and show that $d = 1 / 3$ is the worst case.
In terms of $u$, $z$, and $d$, we have $s = S - d z$, $\bar s = \bar S - d \bar z$, and $m = 1 - d$.
This gives $\hat \mu(1 / 3) = \nu$ and
\[
    \hat \mu'(d) = \frac{8 (z \bar s^2 + \bar z s^2)}{m^2} , \qquad
    d \hat \mu'(d) - \hat \mu(d) = \frac{8 (S \bar s^2 + \bar S s^2)}{m^2} - 1
    \ge 8 S \bar S - 1 > 0 .
\]
In particular, $\hat \mu(d)$ increases with $d$.
Since $\alpha$ is proportional to $1 / d$ and $\hat \mu(d) / d$ also increases by the second formula, $\alpha \hat \mu(d)$ increases with $d$.
Hence the first inequality is hardest to satisfy at $d = 1 / 3$.

The second inequality for $\mu = \hat \mu(d)$ is equivalent to
\[
    \frac{\hat \mu(d)}{1 - \hat \mu(d)} (\alpha - \beta + 1) \le \beta - 1 - K ,
\]
where the right side does not depend on $d$.
We show that the left side is nondecreasing in $d$.
Since $\beta - 1 \le p \alpha$, its logarithmic derivative is at least
\[
    \frac{\hat \mu'(d)}{\hat \mu(d) (1 - \hat \mu(d))} - \frac{1}{d (1 - p)} ,
\]
so it suffices to show that $d (1 - p) \hat \mu'(d) \ge \hat \mu(d) (1 - \hat \mu(d))$.
Since $\hat \mu(d) > 0$ and $m \ge 2 / 3$, we have $(s / m) (\bar s / m) < 3 / 16$, so one of the two factors is less than $1 / 4$.
By symmetry, we can assume that $s / m < 1 / 4$.
Then $z > S$, since otherwise $s = S - d z \ge S m \ge m / 3$.
Hence the player's share of the first battlefield is larger than her share of the second, so $p \le x / S = 1 - s / S$.
Since $d z = S - s$, we obtain
\[
    d (1 - p) \hat \mu'(d)
    \ge \frac{s}{S} \cdot \frac{8 (S - s) \bar s^2}{m^2}
    = (1 - \hat \mu(d)) \Big(1 - \frac{s}{S}\Big) \Big(1 - \frac{s}{m}\Big)
    \ge (1 - \hat \mu(d)) \hat \mu(d) .
\]
The last inequality uses $\hat \mu(d) = 1 - 8 s (1 - s / m)$ and $1 / S + 1 / m \le 9 / 2 < 8 (1 - s / m)$.
Thus it suffices to consider $d = 1 / 3$.
Then $\hat \mu(d) = \nu$ and $\alpha = F / (z \bar z)$, so the two inequalities are those in \eqref{eq:fields:bern2}.

\paragraph{The polynomials.}
Let $\eta = 2 u$ for $u \le 1 / 2$ and $\eta = 2 u - 1$ for $u \ge 1 / 2$.
We use the tensor product of the Bernstein bases of degree three in $\eta$ and degree two in $z$.
The following matrices contain the coefficients of four polynomials, multiplied by $100$.
The row is the index in $\eta$, and the column is the index in $z$, both in increasing order.
\[
\begin{array}{ll}
 C_L = \begin{pmatrix}
 95 & 97 & 100 \\ 89 & 104 & 145 \\ 92 & 83 & 233 \\ 87 & 20 & 350
 \end{pmatrix} ,
&
 D_L = \begin{pmatrix}
 189 & 195 & 200 \\ 197 & 171 & 214 \\ 145 & 201 & 166 \\ 105 & 234 & 132
 \end{pmatrix} , \\[4pt]
 C_R = \begin{pmatrix}
 87 & 168 & 0 \\ 65 & 170 & 17 \\ 82 & 152 & 37 \\ 100 & 81 & 41
 \end{pmatrix} ,
&
 D_R = \begin{pmatrix}
 105 & 171 & 209 \\ 116 & 100 & 223 \\ 141 & 100 & 196 \\ 200 & 100 & 127
 \end{pmatrix} .
\end{array}
\]
We denote the polynomials by the same symbols and let $(F, \beta) = (\bar z C_L, D_L)$ for $u \le 1 / 2$ and $(F, \beta) = (z C_R, D_R)$ for $u \ge 1 / 2$.
The function $\alpha$ does not jump upward at $S = 1 / 3$, $S = 1 / 2$, and $S = 2 / 3$, respectively, if
\begin{equation}\label{eq:fields:jumps}
    C_L(0, z) \le 1 , \qquad
    \bar z C_L(1, z) \ge z C_R(0, z) , \qquad
    C_R(1, z) \ge \Big(1 - \frac{2 z}{5}\Big)^2 .
\end{equation}
For the third inequality, note that at $S = 2 / 3$ we have $p = 3 d \bar z \le \bar z$ and hence $g \le 1 - 2 z / 5$.

The program \texttt{two\_goods.py} verifies \eqref{eq:fields:bern1}, \eqref{eq:fields:bern2}, and \eqref{eq:fields:jumps} in rational arithmetic.
The entries of $D_L$ and $D_R$ imply $\beta \ge 1$.
There remain eleven inequalities, namely the three in \eqref{eq:fields:jumps} and four for each half of the range of $u$.
We first remove common factors.
For $u \le 1 / 2$, we divide $4 P F - z \bar z \beta^2$ and the differences in \eqref{eq:fields:bern2} by $\bar z$, and for $u \ge 1 / 2$, we divide all four differences by $z$.
The condition $\nu \ge 0$ in \eqref{eq:fields:bern2} describes a triangle on each half.
We parametrize these triangles by $\eta$ and $y \in [0, 1]$ with $z = 1 - (1 - \eta) (1 - y) / 2$ for $u \le 1 / 2$ and $z = \eta y / 2$ for $u \ge 1 / 2$.
We then expand each polynomial in the Bernstein basis of degree $(8, 5)$ and bisect the range of each variable three times.
All $11 \cdot 64 \cdot 9 \cdot 6 = 38016$ coefficients are nonnegative, so the inequalities hold.
For $4 P F - z \bar z \beta^2$ after the division, the only zero coefficients are at corners with $z = 0$ or $z = 1$, so this inequality is strict for $0 < z < 1$.

\paragraph{The end of a path.}
We now prove the claims about $E$, beginning with the paths.
For $0 < X < d$, the right side of the path equation is smooth between the totals at which the formulas change, and at such a total we continue with the next formula.
We claim that a path that starts with $v > 0$ ends at some $R < 1$.
Along the path, the opponents' spending $s = r - X$ stays bounded away from zero, since $T(0) = 0$ and $T(s) > r$.
Their spending $\bar s = 1 - r - (d - X)$ on the second battlefield can only tend to zero if $r > 2 / 3$.
There, $p = (d - X) / (1 - r)$ satisfies
\[
    p' = \frac{p - h}{1 - r} \le -\frac{p}{1 - r} ,
\]
since $h = 2 p / g \ge 2 p$.
Hence $p / (1 - r)$ is nonincreasing and $p$ stays below one, so $\bar s = (1 - r) (1 - p)$ is positive.
If the path continued until $r = 1$, then $p$ would tend to zero and $\bar s / (1 - r)$ to one.
The expression in brackets in the definition of $T$ would then be $1 - \Theta(\sqrt{1 - r})$, which is less than $r$ for $r$ close to one, and the lower bound $s = r - X$ is also less than $r$.
This contradicts $T(s) > r$.
The same estimates bound $R$ away from one uniformly on compact sets of starting points at which the opponents spend positive amounts on both battlefields.

A path also ends if it reaches $X = d$, since $v \le d - X$.
This includes the point $(S, x) = (1 / 2, d)$, at which $h$ is not bounded.
Before the end of a path, all functions that we use are bounded and piecewise smooth along it.
If $s$ equals a value at which $T$ has a kink for a set of totals $r$ of positive measure, then the derivative of $s$ is zero at almost all of them.
Thus the derivative of $T$ along the path does not depend on the choice of $M$ at weak corners.

\paragraph{The derivative with respect to the expenditure.}
Fix $S$, and consider starting points $x$ with $0 < x < d$ and $v(S, x) > 0$.
Paths from different starting points do not cross before they end.
Hence a larger $x$ gives a larger $X(r)$ and a smaller $v(r, X(r))$ for every $r$, and the path ends no later.
We define the integrand to be zero after the end of the path.
For fixed $r$, it is then a nonincreasing function of $x$, and where it is positive, it is locally Lipschitz continuous with derivative $-\rho M Y$ almost everywhere.

As $x$ increases to the value at which the path ends at $r$, the integrand at $r$ tends to zero.
To see this, consider first a zero of $v$ with $0 < X < d$.
By the second inequality in \eqref{eq:fields:path}, the derivative of $v$ along a path is
\begin{equation}\label{eq:fields:slope}
    \frac{M}{\alpha} (\alpha \mu - \beta) \le -\frac{M}{\alpha} + O(v) .
\end{equation}
Since $M \ge 1 / 2$, it is negative and bounded away from zero near this zero, also if the formulas change there.
Hence nearby paths end close to this zero.
If instead the path reaches $X = d$, we use $v \le d - X$ and the monotonicity of $X$ in $x$.

By Tonelli's theorem, the difference of the values of $E(S, \cdot)$ at two starting points is therefore the integral of $-J$ between them.
Since $J \le \rho \alpha v$, the function $E(S, \cdot)$ is locally Lipschitz continuous, and its derivative is $-J$ almost everywhere.
Moreover, $J$ is locally bounded below by a positive constant, as we see by considering only the first part of the path.
Moving the starting point along its path changes $E$ by the integral of $-\rho v$ over this part of the path.
Hence $E$ is locally Lipschitz continuous in both variables, also at totals at which the formulas change.

\paragraph{The derivative along a trajectory.}
Consider a trajectory in the limit set and a time $t$ with $v > 0$ at which $E$ is differentiable along the trajectory.
We compare $E$ at the times $t$ and $t + \epsilon$ in two steps, where $\epsilon$ can have either sign.
We first follow the path from the current profile to the total $S(t + \epsilon)$ and then change the player's expenditure at this total to $x(t + \epsilon)$.
Suppose first that the formulas do not change at $S(t)$.
Then the first step changes $E$ by $-\rho v Z \epsilon + o(|\epsilon|)$, and the second step changes the expenditure by $(z_i - h_i Z) \epsilon + o(|\epsilon|)$.
By the bounds on $J$, the difference quotients of $E$ in the second step lie between $-\rho \alpha v + o(1)$ and a negative constant.
Hence $-a_i \dot E_i = \rho [z_i Z + L_i z_i (z_i - h_i Z)]$ with $0 < L_i \le \alpha_i$, as we claimed.
If the second inequality in \eqref{eq:fields:path} is strict on an initial segment of the path, then $J$ is locally smaller than $\rho \alpha v$ by a uniform amount, so $L_i < \alpha_i$.

At almost every time at which the formulas change at $S(t)$, we have $Z = 0$.
Then $S(t + \epsilon) = S(t) + o(|\epsilon|)$, and by Lipschitz continuity it suffices to change the expenditure at the total $S(t)$.
The conclusion is the same.
For $v < 0$, it follows by interchanging the battlefields.

\paragraph{Continuity at zero displacement.}
Finally, we show that $E$ tends to zero as $v \downarrow 0$ on the limit set.
Consider a sequence of starting points with $v > 0$ that converges to a point $(S, x)$ with $v(S, x) = 0$.
If $0 < x < d$, then by \eqref{eq:fields:slope} the paths end close to this point, so $E$ tends to zero.
If $x = d$, then $v \le d - X$ is small along the whole path.
Since $R$ is bounded away from one, $\rho$ is bounded along the paths, and $E$ again tends to zero.

It remains to consider $x = 0$.
If $S \ge 1 / 2$, then the functions $\alpha$, $\beta$, and $h$ for totals above $1 / 2$ extend smoothly to $x = 0$, so the argument for $0 < x < d$ still applies to the part of the path above $1 / 2$.
If $S \le 1 / 2$, then the assumption that spending nothing is a best response is equivalent to $w \le S (m - S) / (1 - S)^2$.
The right side is nondecreasing for $S \le 1 / 2$, since $m / (1 + d) \ge 1 / 2$.
Hence spending nothing is also a best response if the total is $r \in [S, 1 / 2]$ and the player spends nothing, so $v(r, X) \le v(r, 0) = 0$ for these $r$.
Thus the part of the integral up to the total $1 / 2$ tends to zero.
Since $h$ is at most a constant times $X$ below the total $1 / 2$, paths that reach this total do so with expenditures that tend to zero, and we can apply the argument for $S \ge 1 / 2$ from there.
Hence $E$ is continuous on the limit set, which completes the proof.
\end{proof}

\subsection{Proof of Corollary~\ref{cor:common}}\label{app:cor:common:proof}
\begin{proof}
We divide each player's utility by her factor $w_i$ and normalize the common values such that $\sum_j v_j = 1$.
Then the utilities sum to one at every profile.
By \cref{lem:blotto:limits}, best responses exist and are continuous along the trajectory and at all its limit points.
We first bound the Nash gap and then deduce that the expenditures converge.

\paragraph{Decay of the Nash gap.}
Let $M_i$ be the maximum utility that player $i$ can attain against the current expenditures of the other players, and let $G = \sum_i M_i - 1$, which is the sum of the players' gains from deviating.
Since a positive expenditure stays positive, the set of positive expenditures changes at most $n m$ times.
On each time interval on which it does not change, the functions $M_i$ are locally Lipschitz continuous along the trajectory, since positive expenditures are locally bounded away from zero.

Suppose first that all speeds equal $a$, and let $b$ be the profile of best responses.
To bound the increase of $M_i$ over a short time interval, we evaluate the utility of player $i$'s best response at the end of the interval.
Since $u_i(y_i, \cdot)$ is convex in the other players' expenditures and these expenditures move toward $b_{-i}$, this gives, at almost every time,
\[
    \frac{\dot M_i}{a} \le \lim_{\theta \uparrow 1} u_i\big(b_i, (1 - \theta) x_{-i} + \theta b_{-i}\big) - M_i .
\]
Here we take $\theta < 1$ so that every battlefield keeps positive spending from the other players, and the limit exists because the expression is a bounded convex function of $\theta$.
As $\theta \uparrow 1$, player $i$'s winning probability on a battlefield tends to her winning probability at the profile $b$ if some best response assigns a positive amount to this battlefield, and to zero otherwise.
Hence the limits on the right sum to at most one.
Summing over $i$ gives $\dot G \le -a G$ on each interval, and since $G$ is continuous, $G(t) \le e^{-a t} G(0)$.

For two players with different speeds, we divide each player's maximum utility $M_i$ by the speed of her opponent, as in the proof for two players in \cref{thm:social}.
Let $u_1^*$ be the first player's utility at a Nash equilibrium, which exists by \cref{lem:blotto:limits}.
Testing the equilibrium action of each player against the current action of the other shows that $M_1 \ge u_1^*$ and $M_2 \ge 1 - u_1^*$.
Thus $(M_1 - u_1^*) / a_2 + (M_2 - 1 + u_1^*) / a_1$ is nonnegative, its derivative is at most $-G$, and $G$ is at least $\amin$ times this quantity.
This weighted sum lies between $G / \amax$ and $G / \amin$ and decays at least as fast as $e^{-\amin t}$ times its initial value.
This proves the stated inequality after we undo the common normalization of the values.

\paragraph{Uniqueness of the equilibrium.}
We use the scores $z_{ij} = f_{ij}(x_{ij})$ as variables, and for this comparison we allow the players to leave part of their budgets unspent.
Player $i$'s feasible set of scores is then the convex set given by $\sum_j f_{ij}^{-1}(z_{ij}) \le B_i$, and her utility is concave in her own scores.
If at least two players spend on every battlefield, increasing any one score strictly increases the player's utility, so every best response exhausts the budget and is also a best response in the original game.

Consider a battlefield $j$ with total score $T$, let $p_i$ be the winning probability of player $i$ on it, and let $\delta_i$ be a change in her score.
The derivative of the negative marginal utilities with respect to the scores on this battlefield, multiplied by $T^2 / v_j$, defines the quadratic form
\[
    \sum_i \delta_i^2 + \Big(\sum_i \delta_i\Big)^2 - 2 \Big(\sum_i \delta_i\Big) \sum_i p_i \delta_i .
\]
It is positive definite, since $\|p\|_2 < 1$ if at least two players spend on the battlefield, and hence $2 |\sum_i \delta_i| \cdot |\sum_i p_i \delta_i| < \|\delta\|^2 + (\sum_i \delta_i)^2$ for $\delta \ne 0$.
Suppose that there are two distinct equilibria.
At every profile of scores on the segment between them, at least two players spend on each battlefield.
Strict monotonicity along this segment contradicts the variational inequalities at the two equilibria, so the equilibrium is unique.

\paragraph{Convergence of the expenditures.}
The Nash gap is continuous at every limit point and tends to zero, so every limit point is the Nash equilibrium.
Near the equilibrium, each utility is uniformly strongly concave in the player's own scores.
Thus the squared distance between the current scores and the scores of the best responses is at most $C G$ for a constant $C$, by the optimality conditions.

The inverse score functions $f_{ij}^{-1}$ are Lipschitz continuous on the relevant intervals.
At an equilibrium expenditure in $[0, B_i)$, this follows from a positive secant slope of $f_{ij}$ farther to the right.
At an equilibrium expenditure equal to the whole budget $B_i$, the left derivative of $f_{ij}$ must be positive, since otherwise transferring a little to a battlefield on which other players spend would strictly increase the player's utility.
Consequently, the velocities of the expenditures are $O(\sqrt G)$, and integrating them from $t$ to infinity gives the bound on the distance to the equilibrium.
\end{proof}

\subsection{Proof of Theorem~\ref{thm:balanced}}\label{app:balanced}
\begin{proof}
Dividing each player's utility by a constant, we can assume that all players have the same values $v_j$ with $\sum_j v_j = 1$.
We measure the expenditures on battlefield $j$ in units of $v_j$ and let $y_{ij} = x_{ij} / v_j$ and $S_j = \sum_i y_{ij}$.
We use the inner product $\langle f, g \rangle = \sum_j v_j f_j g_j$ for vectors indexed by the battlefields, and we call $\langle \one, f \rangle$ the average of $f$.
In sums with such vectors, a number stands for the constant vector.
The average of $y_i$ is $B_i$, and the average of $S$ is one.
At the proportional equilibrium, $y_{ij} = B_i$ for every $i$ and $j$.

We first suppose that no budget is small and show that a weighted sum of squared distances to the equilibrium decreases.
We then consider budgets within five percent of the largest, which can be arbitrarily small, and compare the expenditures on two battlefields.
\Cref{app:rates:balanced} shows that the distance to the equilibrium and the Nash gap decay exponentially.

\paragraph{No small budgets: the best responses.}
Suppose that $1 / 14 \le B_i \le (1 + \sqrt{11 / 27}) / 2$ for every player $i$, and let $R_i = 1 - B_i$.
We normalize the expenditures of player $i$'s opponents to have the average one, and we compare them with $S$.
Let
\[
    r_{ij} = \frac{S_j - y_{ij}}{R_i} , \qquad d_{ij} = r_{ij} - S_j ,
\]
so $r_i$ has the average one and $d_i$ has the average zero.

Player $i$'s marginal utility at the expenditure $z$ on battlefield $j$ in these units is $R_i r_{ij} / (R_i r_{ij} + z)^2$.
At a best response, it is the same on all battlefields on which she spends.
Hence the total on battlefield $j$ after her best response is
\[
    t_{ij} = \max\{R_i r_{ij}, \sqrt{\tau_i r_{ij}}\} ,
\]
where $\tau_i > 0$ is determined by her budget, i.e., $\langle \one, t_i \rangle = 1$.
For small $\tau_i$ this average is $R_i < 1$, and it is strictly increasing in $\tau_i$ once it exceeds $R_i$.
Hence $\tau_i$ is unique, and it depends continuously on $r_i$, also if some entries of $r_i$ are zero.

Let $H_i = r_i - t_i$, which has the average zero.
Then $\dot y_i = a_i (t_i - S) = a_i (d_i - H_i)$.
We claim that
\begin{equation}\label{eq:balanced:response}
    \langle r_i, H_i \rangle \ge (2 - B_i) \|H_i\|^2 ,
\end{equation}
with strict inequality if $H_i \ne 0$.
Since $H_i$ has the average zero, we can replace $r_i$ by $r_i - \tau_i$ on the left side.
We then prove the inequality separately for each battlefield.
If the best response is positive on battlefield $j$, then
\[
    H_{ij} = (r_{ij} - \tau_i) \frac{\sqrt{r_{ij}}}{\sqrt{r_{ij}} + \sqrt{\tau_i}} ,
    \qquad \frac{\sqrt{r_{ij}}}{\sqrt{r_{ij}} + \sqrt{\tau_i}} \le \frac{1}{1 + R_i} ,
\]
which implies $(r_{ij} - \tau_i) H_{ij} \ge (1 + R_i) H_{ij}^2$.
If it is zero, then $H_{ij} = B_i r_{ij}$ and $\tau_i \le R_i^2 r_{ij}$, and the same inequality follows directly.
It is strict if $H_{ij} < 0$, which holds for some battlefield if $H_i \ne 0$.
This proves \eqref{eq:balanced:response}.

\paragraph{No small budgets: a decreasing function.}
Let $c_i = 2 / 7$ if $B_i < 1 / 5$ and $c_i = B_i / R_i$ otherwise, and let
\[
    V = \sum_i \frac{\|y_i - B_i\|^2}{2 c_i a_i} .
\]
We claim that
\[
    -\dot V = \sum_i \frac{D_i}{c_i} , \qquad
    D_i = \langle y_i - B_i \tau_i, S - t_i \rangle + c_i \langle \tau_i - S, y_i - B_i S \rangle .
\]
Indeed, $-\dot V = \sum_i \langle y_i - B_i, S - t_i \rangle / c_i$, and we can replace $B_i$ by $B_i \tau_i$ since $S - t_i$ has the average zero.
The second terms in $D_i / c_i$ sum to zero, since $y_i - B_i S$ has the average zero and $\sum_i (y_i - B_i S) = 0$.

We show that every $D_i$ is nonnegative.
Suppose first that $1 / 5 \le B_i \le 2 / 3$, so $c_i = B_i / R_i$.
Since $y_i = B_i S - R_i d_i = B_i r_i - d_i$ and $S - t_i = H_i - d_i$, we obtain
\[
    D_i = R_i \|d_i\|^2 + B_i \langle r_i, H_i \rangle - \langle d_i, H_i \rangle .
\]
On this interval, $4 B_i R_i (2 - B_i) > 1$.
By \eqref{eq:balanced:response} and completing the square, $D_i \ge 0$, with equality only if $d_i = H_i = 0$.

For the remaining players, we prove nonnegativity separately for each battlefield.
Consider a battlefield with $S > 0$, and omit the indices.
Let $p = y / S$ be the player's current winning probability, and let $A = \tau / S$ and $T = t / S$, so
\[
    T = \max\big\{1 - p, \sqrt{A (1 - p) / R}\big\} .
\]
The contribution of this battlefield to $D_i$, divided by its value and by $S^2$, is
\[
    F = (p - B A) (1 - T) + c (A - 1) (p - B) .
\]
We show that $F \ge 0$, with strict inequality if $p > 0$ and $A > 0$, unless $p = B$ and $T = 1$.
If $p = 1$, then $T = 0$ and $F = 1 - c R + A (c R - B) > 0$, since $B \le c R < 1$.
We therefore assume that $p < 1$.

Suppose first that the player's best response on this battlefield is zero.
Then $T = 1 - p$ and $0 \le A \le R (1 - p)$, and $F$ is affine in $A$.
At the two endpoints of the interval for $A$, it equals
\[
    p^2 - c p + c B
    \qquad\text{and}\qquad
    (1 + B R - c R) p^2 - B (R + c B) p + c B^2 .
\]
If $1 / 14 \le B < 1 / 5$, then $c = 2 / 7$.
In this case, the first expression is nonnegative since $c \le 4 B$, and the second is strictly positive since its discriminant divided by $B^2$ is $(81 B^2 - 142 B + 9) / 49 < 0$.
If $B > 2 / 3$, then $c = B / R$, and both expressions attain their minimum over $p \in [0, 1]$ at $p = 1$.
For the second expression, $R$ times its derivative at $p = 1$ is $2 R^2 (1 + B) - B (R^2 + B^2)$, which is at most zero for $B \ge 2 / 3$.
At $p = 1$, both expressions equal $R > 0$.

Suppose now that the best response is positive, so $A = R T^2 / (1 - p)$.
With $z = p - B$ and $h = T - 1$, we have
\[
    (1 - p) F = (c + h) z^2 + [c R (2 + h) + 2 B - 1] h z + B R (2 + h) h^2 .
\]
The quadratic part of this polynomial in $(z, h)$ is positive definite if $(1 - 2 c R)^2 < 4 B R$.
For $B < 1 / 5$, the difference of the two sides is convex in $B$, so it suffices to check this at the endpoints $1 / 14$ and $1 / 5$.
For $B > 2 / 3$, we have $c R = B$, and the inequality is equivalent to $B R > 1 / 8$, which holds since $B R \ge 4 / 27$.

On each ray from $(z, h) = (0, 0)$, the polynomial divided by the squared distance to the origin is therefore an affine function with a positive initial value.
Hence it is positive along the whole ray up to the boundary of the convex domain given by $0 \le p \le 1$ and $T \ge 1 - p$, provided that the polynomial is nonnegative on this boundary.
We check the parts of the boundary in turn.
\begin{itemize}
\item On the side $T = 1 - p$, the best response is zero, and we have already shown that $F > 0$ if $A > 0$.
\item At $p = 1$, the polynomial equals $R T^2 [B (T - 1) + c R] \ge 0$.
\item At $p = 0$ and $T \ge 1$, the polynomial divided by $B$ is $R T^2 (T - 1) - c (R T^2 - 1)$.
For $B < 1 / 5$ this is positive.
Indeed, if $R T^2 > 1$, then $R T^2 (T - 1) / (R T^2 - 1) \ge T^2 / (T + 1) \ge 1 / 2 > c$.
For $B > 2 / 3$ it equals $R T^3 - T^2 + B / R$, which is nonnegative since $B R \ge 4 / 27$.
\item On the ray with $z = 0$ and $h > 0$, which does not reach the boundary, the polynomial is $B R (2 + h) h^2 > 0$.
\end{itemize}
This proves the claim about $F$.

\paragraph{No small budgets: convergence.}
Every $D_i$ is nonnegative, so $V$ is nonincreasing.
At a profile with $S_j > 0$ for every battlefield, $D_i = 0$ implies $y_i = B_i S$ and $t_i = S$.
For $1 / 5 \le B_i \le 2 / 3$, this follows from $d_i = H_i = 0$.
For the other players, every battlefield has $p = B_i$ and $T = 1$ or $p = 0$.
Since $\sum_j v_j S_j p_{ij} = B_i = B_i \sum_j v_j S_j$, the second case does not occur.

By \cref{lem:blotto:limits}, $S_j > 0$ for every battlefield at all limit points.
Since $V$ is constant along every trajectory in the limit set, all $D_i$ vanish there.
Hence at every limit point, $r_i = S = t_i$ for every player.
Since $R_i < 1$, the formula for $t_i$ gives $S_j = \sqrt{\tau_i S_j}$ and thus $S_j = \tau_i$ for every battlefield $j$.
The average of $S$ is one, so $S_j = 1$ and $y_{ij} = B_i$, which is the proportional equilibrium.

\paragraph{Comparable budgets: normalization.}
Let $\Delta = \max_i B_i$, and suppose now that $\min_i B_i \ge 19 \Delta / 20$.
If $\Delta \ge 10 / 133$, then $\min_i B_i \ge 1 / 14$ and $\Delta \le 20 / 39$, and we can apply the argument above.
We therefore assume that $\Delta < 10 / 133$, and we let $R = 123 / 133$, so $1 - B_i > R$ for every player.

We consider only profiles in the limit set, and we use that a complete trajectory in the limit set passes through each of them.
By \cref{lem:blotto:limits}, the spending of each player's opponents on each battlefield is bounded away from zero there.
We divide all expenditures $y_{ij}$ by the largest value of $S_j$ over all battlefields and all profiles in the limit set, and we use the same symbols for the resulting numbers.
Let $s_{ij} = S_j - y_{ij}$.
Then $S_j \le 1$, and the averages of $S$, $y_i$, and $s_i$ are $e$, $B_i e$, and $(1 - B_i) e$ for some $e \in (0, 1]$.
In these units,
\[
    \dot y_{ij} = a_i (t_{ij} - S_j) , \qquad
    t_{ij} = \max\{s_{ij}, c_i \sqrt{s_{ij}}\} , \qquad
    \sum_j v_j t_{ij} = e ,
\]
where the factor $c_i > 0$ depends on the profile.
Since $\sqrt s \ge s$ for $0 \le s \le 1$, the last equation gives $c_i \le 1 / R$.
A best response is at most $\max_s (c_i \sqrt s - s) = c_i^2 / 4$.
Along a complete trajectory, every expenditure is a weighted average of past best responses, so
\[
    y_{ij} \le \frac{1}{4 R^2} < 0.293 .
\]

We compare the two battlefields on which the players' expenditures differ the most.
To show that these differences decrease, we need that the difference quotient of $s \mapsto c_i \sqrt s$ between the opponents' expenditures on these two battlefields is at most one.
For this purpose, we bound the opponents' expenditures from below and the factors $c_i$ from above.

\paragraph{Comparable budgets: bounds on the factors.}
Let $u_* > 0$ be the minimum of $\sqrt{s_{ij}}$ over all players, battlefields, and profiles in the limit set, and let $q = \Delta e / (1 - e)$, with $q = \infty$ if $e = 1$.
Consider a profile at which $S_j = 1$ for some battlefield $j$, which is the largest possible value.
Since $\dot S_j = 0$ at this profile, some player with a positive expenditure on this battlefield has $t_{ij} \ge 1$, and hence $c_i \ge 1$.
By concavity, $\sqrt s \ge (s + u_*) / (1 + u_*)$ on $[u_*^2, 1]$.
Averaging this bound with $s = s_{ij}$ gives $e \ge c_i ((1 - B_i) e + u_*) / (1 + u_*)$ for every player.
For the player with $c_i \ge 1$, it follows that $B_i e \ge u_* (1 - e)$.
Thus
\begin{equation}\label{eq:balanced:upper}
    q \ge u_* , \qquad
    c_i \le \frac{e (1 + u_*)}{R e + u_*} \quad\text{for every player } i .
\end{equation}

For a lower bound on $c_i$, suppose that $c_i < 1$, and let $\vartheta = (1 - \sqrt{1 - c_i^2}) / 2$, so $c_i^2 = 4 \vartheta (1 - \vartheta)$.
Completing the square in $\sqrt s$ shows that $(c_i \sqrt s - s)_+ \le \vartheta (1 - s)$ for $0 \le s \le 1$.
Averaging this bound gives $B_i e \le \vartheta (1 - (1 - B_i) e)$, so $B_i e / (1 - e) \le \vartheta / (1 - \vartheta) < 1$.
Since $B_i e / (1 - e) \ge 19 q / 20$, we obtain for all players, including those with $c_i \ge 1$,
\[
    c_i^2 \ge C := \frac{4 w}{(1 + w)^2} , \qquad w = \min\{19 q / 20, 1\} .
\]

\paragraph{Comparable budgets: the opponents' expenditures.}
We first show that $q > 1 / 10$.
Suppose instead that $q \le 1 / 10$, so $\sqrt C \ge \frac74 \sqrt q$.
We consider a player $i$ and a battlefield $j$ for which $s_{ij}$ is small, and we want to show that her opponents then increase their expenditures.
This can fail if player $i$ herself spends a lot on this battlefield, so we have to control her expenditure as well.

For each player $i$, let $A_i = \max_{l \ne i} a_l$.
If $a_i \ge 2 A_i$, player $i$ adjusts so fast that her expenditure is close to a recent best response.
Indeed, $\dot s_{ij} \ge -A_i s_{ij}$, and her best response is at most $\sqrt{s_{ij}} / R$, so
\[
    y_{ij}(t) \le \frac1R \int_0^\infty a_i e^{-a_i h} \sqrt{s_{ij}(t - h)} \dd h
    \le \frac{4}{3 R} \sqrt{s_{ij}(t)} < \frac32 \sqrt{s_{ij}(t)} .
\]
For the other players, we include a fraction of their expenditure in the quantity that we minimize.
Let $\kappa_i = 0$ if $a_i \ge 2 A_i$ and $\kappa_i = 3 / 5$ otherwise, and consider the minimum of $\sqrt{s_{ij}} + \kappa_i y_{ij}$ over all players, battlefields, and profiles in the limit set.

We claim that this minimum is at most $L := 8 q / 5$.
Suppose that it is larger.
We have shown that $c_i \ge 1$ for some player $i$ at some profile in the limit set, and we consider this player and this profile.
Let $u = \sqrt{s_{ij}}$ for a battlefield $j$.
Since $u + \kappa_i y_{ij} > L$, we have $(L - u) (1 - u) \le \frac35 y_{ij}$, and rearranging gives
\[
    u - u^2 \ge \frac{L (1 - u^2) - \frac35 y_{ij}}{1 + L} .
\]
This inequality is strict if $u < 1$, which holds for some battlefield since $(1 - B_i) e < 1$.
We average it over the battlefields.
The average of the left side is at most $B_i e$, since $c_i \ge 1$.
Hence $L (1 - e) < \frac85 B_i e$, which contradicts the definitions of $L$ and $q$.

Consider now a minimizer, and omit the indices $i$ and $j$, so $u = \sqrt{s_{ij}}$, $y = y_{ij}$, and $u + \kappa y \le 8 q / 5$.
Every opponent $l$ spends at most $u^2$ on this battlefield.
Since $s_{lj} \ge y$ and by the choice of the minimizer,
\[
    \sqrt{s_{lj}} \ge \max\big\{\sqrt y, \, u - \tfrac35 u^2\big\} .
\]
We claim that
\begin{equation}\label{eq:balanced:claim}
    \sqrt C \max\big\{\sqrt y, \, u - \tfrac35 u^2\big\} > y + u^2 + 2 \kappa u \frac{a_i}{A_i} y .
\end{equation}
Since $S_j = y + u^2$, every opponent $l$ then has $t_{lj} - S_j > 2 \kappa u (a_i / A_i) y$.
The opponents' speeds sum to at least $A_i$, so $\dot s_{ij} > 2 \kappa u a_i y$.
Since $\dot y \ge -a_i y$, the derivative of $\sqrt{s_{ij}} + \kappa y$ along the complete trajectory through the minimizer is positive, which is a contradiction.

To prove \eqref{eq:balanced:claim}, we consider three cases.
\begin{itemize}
\item Suppose that $y \le u^2$.
Since $\kappa = 0$ or $a_i / A_i < 2$, it suffices that $\frac74 \sqrt q (1 - \frac35 u) > (2 + \frac{12}{5} u) u$.
This holds since $u \le 8 q / 5$ and $q \le 1 / 10$.
\item Suppose that $y \ge u^2$ and $a_i \ge 2 A_i$, so $\kappa = 0$.
It suffices that $\frac74 \sqrt q > \sqrt y + u^2 / \sqrt y$.
The right side is increasing in $y$ for $y \ge u^2$, and we have $y < 3 u / 2$.
At $y = 3 u / 2$, the right side divided by $\sqrt q$ is at most $\sqrt{12 / 5} + \frac{4}{25} \sqrt{16 / 15} < \frac74$.
\item Suppose that $y \ge u^2$ and $a_i < 2 A_i$, so $\kappa = 3 / 5$.
Let $v = 5 u / (8 q)$.
Then $y \le \frac{8 q}{3} (1 - v)$ and $u^2 / \sqrt y \le u$.
Since $\sqrt{1 - v} \le 1 - v / 2$, the right side of \eqref{eq:balanced:claim} divided by $\sqrt{y q}$ is at most
\[
    \sqrt{8 / 3} \, (1 - v / 2) (1 + 0.384 v) + 0.507 v < \frac74 \qquad (0 \le v \le 1) .
\]
The last inequality follows by maximizing the quadratic function on the left.
\end{itemize}
This proves that $q > 1 / 10$.

We next show that $u_* > 0.42$.
Suppose that $u := u_* \le 0.42$, and let $r = \max\{u, 1 / 10\}$, so $q \ge r$ by \eqref{eq:balanced:upper} and the first step.
At a profile, player, and battlefield at which $s_{ij} = u^2$ is minimal, $\dot s_{ij} = 0$, so some opponent $l$ has $t_{lj} \le S_j$.
Let $Y = S_j$.
Since $s_{lj} \ge u^2$ and $s_{lj} \ge Y - u^2$, we obtain
\[
    \sqrt C u \le Y \le 0.293 + u^2 , \qquad Y^2 \ge C (Y - u^2) .
\]
On the other hand, since $w \ge 0.95 r$,
\[
    C \ge \frac{3.8 r}{(1 + 0.95 r)^2} > \frac{(0.293 + r^2)^2}{0.293} \ge 4 r^2 .
\]
For the second inequality, the left side is concave in $r$ and the right side is convex, so it suffices to check $r = 0.1$ and $r = 0.42$.
Hence $Y > 2 u^2$, and in this range $Y^2 / (Y - u^2)$ is increasing in $Y$.
At the largest possible value $Y = 0.293 + u^2$, it equals $(0.293 + u^2)^2 / 0.293 < C$, which is a contradiction.

\paragraph{Comparable budgets: the two battlefields with the largest difference.}
Let $b = 0.42$.
Since $q \ge u_* > b$ and $R e < 1$, \eqref{eq:balanced:upper} gives
\[
    e \ge e_0 := \frac{b}{b + 10 / 133} , \qquad
    c_i \le L(e) := \frac{e (1 + b)}{R e + b} .
\]
As above, every expenditure is therefore at most $L(e)^2 / 4$.
We need the inequality
\begin{equation}\label{eq:balanced:sum}
    R e - \frac{L(e)^2}{4} > b^2 + (L(e) - b)^2 .
\end{equation}
It holds at $e_0$, where $L(e_0) = 1$.
On $[e_0, 1]$, we have $L(e) < 1.06$ and $L'(e) < 0.42$, so the difference of the two sides increases.

At any profile in the limit set, we choose an ordered pair of battlefields $(j, k)$ that maximizes
\[
    D = \sum_i (z_i)_+ , \qquad z_i = y_{ij} - y_{ik} .
\]
Then $Z = S_j - S_k \ge 0$, since otherwise the reversed pair would give a larger value.
For every set of players, the total expenditure of this set differs between any two battlefields by at most $D$.
In particular, $s_{ik}$ is at least its average minus $D$, i.e., $s_{ik} \ge (1 - B_i) e - D$.
Moreover, $s_{ij} = S_j - y_{ij} \ge D - L(e)^2 / 4$, since $S_j \ge D$.
Hence $s_{ij} + s_{ik} > b^2 + (L(e) - b)^2$ by \eqref{eq:balanced:sum}.
Since both terms on the left exceed $b^2$ and the square root is concave,
\[
    \sqrt{s_{ij}} + \sqrt{s_{ik}} > L(e) \ge c_i .
\]
Consequently, the difference quotient of $s \mapsto c_i \sqrt s$ between $s_{ij}$ and $s_{ik}$ is less than one, and so the difference quotient of $s \mapsto \max\{s, c_i \sqrt s\}$ is at most one.
It is at least $1 / 2$, since the slope of $c_i \sqrt s$ is at least $1 / 2$ wherever $c_i \sqrt s \ge s$.
Subtracting $s$, we see that player $i$'s best responses on the two battlefields differ by $-k_i (s_{ij} - s_{ik})$ for some $k_i \in [0, 1 / 2]$.
Since $s_{ij} - s_{ik} = Z - z_i$, we obtain, as for two parallel links in \cref{sec:budget:route},
\[
    \dot z_i = -a_i [(1 - k_i) z_i + k_i Z] \le -\frac{a_i z_i}{2}
    \qquad\text{if } z_i \ge 0 .
\]
This holds for every maximizing pair, so the upper right derivative of $D$ is at most $-\amin D / 2$.

The trajectories in the limit set are bounded and complete, so $D = 0$ there.
Hence every player spends the same amount per unit of value on all battlefields, which is the proportional equilibrium.
\end{proof}

\subsection{Proof of Theorem~\ref{thm:values}}\label{app:values}

Dividing player $i$'s values by $w_i$ and adjusting these factors, we can assume that $\sum_j v_j = 1$ and that $v_{ij} / v_j$ lies between $1 - \epsilon$ and $1 + \epsilon$.
The proof has three parts.
For part~(i), we measure time such that $\amin = 1$.
In \cref{app:values:moderate}, we suppose that no player has more than a fraction $1 - \eta$ of the total budget for a fixed $\eta > 0$, and we allow $\epsilon$ to depend on $\eta$.
In \cref{app:values:large}, we suppose that one player has almost the entire budget, and we prove a bound with absolute constants.
Together, these two arguments give absolute constants for all games.
For part~(ii), we combine how much each player could attain against the current expenditures of her opponent (\cref{app:values:two}).
\Cref{app:rates:values} proves the claims about local attraction and about the rate of convergence for all positive speeds.

Throughout the proof, $D$ and $c$ denote positive constants that can change from line to line.
Subscripts indicate the parameters on which they can depend.

\subsubsection{Normalization and the Gains from Deviating}\label{app:values:setup}

\paragraph{Normalization at an equilibrium.}
By \cref{lem:blotto:limits}, there is a Nash equilibrium.
We fix one, and we let $v_j^\star$ be the total expenditure on battlefield $j$ at this equilibrium, so $\sum_j v_j^\star = 1$.
We measure both the expenditures and the values on battlefield $j$ in units of $v_j^\star$.
Thus an expenditure $v_j^\star x_{ij}$ and a value $v_j^\star \theta_{ij}$ contribute $v_j^\star \theta_{ij} x_{ij} / S_j$ to the utility, where $S_j = \sum_i x_{ij}$.
We regard the numbers $v_j^\star$ as probabilities, write $\E$ for the expectation over the battlefields, and omit the index of the battlefield.
Then $\E x_i = B_i$ at every profile.
At the equilibrium, the total $S^\star$ is one on every battlefield, so $x_i^\star$ is also player $i$'s equilibrium winning probability.

In these units, the values still differ from one by $O(\epsilon)$.
To see this, we return to the units $v_j$ for a moment, in which each value lies between $1 - \epsilon$ and $1 + \epsilon$.
At the equilibrium, a player with multiplier $\lambda_i$ and value $\theta_i$ wins a battlefield with total expenditure $S$ with probability $(1 - \lambda_i S / \theta_i)_+$.
Suppose that the ratio of the highest to the lowest total were larger than $(1 + \epsilon) / (1 - \epsilon)$.
Then every player's winning probability would be at least as high on the battlefield with the lowest total as on the one with the highest total, and strictly higher if she spends on the latter.
This is impossible, since the probabilities sum to one on both battlefields.
Since the average of the totals is one, all totals are $1 + O(\epsilon)$.

We rescale each player's utility once more so that her equilibrium multiplier is $1 - B_i$.
These factors also differ from one by $O(\epsilon)$.
Indeed, $B_i = \E(1 - \lambda_i^\star / \theta_i)_+$ before this rescaling, which implies
\[
    \min_j \theta_{ij} \le \frac{\lambda_i^\star}{1 - B_i} \le \max_j \theta_{ij} .
\]
From now on, $\theta_i$ denotes the resulting relative value.
Let
\[
    \bar\theta_i = \frac{1 - B_i}{1 - x_i^\star} .
\]
By the first-order conditions at the equilibrium, $\theta_i \le \bar\theta_i$ on every battlefield, with equality if $x_i^\star > 0$.
We have
\begin{equation}\label{eq:values:1}
    \theta_i = 1 + O(\epsilon) , \qquad \bar\theta_i = 1 + O(\epsilon) , \qquad
    |x_i^\star - B_i| \le D \epsilon , \qquad
    \sum_i (\bar\theta_i - 1)^2 \le D_\eta \epsilon ,
\end{equation}
where the last bound holds if no budget exceeds $1 - \eta$.
If $x_i^\star = 0$, the second bound follows from $\theta_i \le \bar\theta_i = 1 - B_i \le 1$.
The third bound then follows from $\bar\theta_i - 1 = (x_i^\star - B_i) / (1 - x_i^\star)$.
For the last bound, we also use that $1 - x_i^\star \ge \eta / 2$ and $\sum_i |x_i^\star - B_i| \le 2$.

\paragraph{Notation for one battlefield.}
On one battlefield, let $x_i$ be the current expenditure of player $i$, $S = \sum_i x_i$ the total, and $s_i = S - x_i$ the total of her opponents.
Let $b_i$ be her best response, $q_i = b_i - x_i$ her displacement, and $t_i = S + q_i$ the total after she alone switches to her best response.
Then $\E x_i = \E b_i = B_i$ and $\E S = \E t_i = 1$, and $s_i > 0$ at every finite time by \eqref{eq:average}.
If $\lambda_i$ is the multiplier of her budget constraint, the first-order conditions give
\[
    t_i = \max\big\{s_i, \sqrt{\theta_i s_i / \lambda_i}\big\} , \qquad
    m_i = \frac{\theta_i s_i}{t_i^2} \le \lambda_i ,
\]
where $m_i$ is her marginal utility at her best response.
We say that player $i$ is \emph{active} on a battlefield if $b_i > 0$, and then $m_i = \lambda_i$.

We also compare these quantities with the current total $S$.
Let
\[
    p_i = \frac{x_i}{S} , \qquad u_i = \frac{q_i}{S} , \qquad
    T_i = \frac{t_i}{S} = 1 + u_i , \qquad \hat p_i = \frac{b_i}{t_i} , \qquad
    Z = \frac{\dot S}{S} = \sum_i a_i u_i .
\]
Thus $p_i$ is player $i$'s current winning probability, and $\hat p_i$ is her winning probability after she alone switches to her best response.

\paragraph{The gains from deviating.}
Player $i$'s maximum utility is $M_i = \E \theta_i \hat p_i$, and the sum of the players' gains is $G = \sum_i \E \theta_i (\hat p_i - p_i)$.
Let
\[
    N_i = \E m_i q_i = \E (\lambda_i - m_i) x_i \ge 0 , \qquad
    \omega_i = \frac{1 - p_i}{T_i^2} = \frac{1 - \hat p_i}{T_i} , \qquad
    g = \sum_i \omega_i u_i^2 .
\]
The two expressions for $N_i$ agree since $\E q_i = 0$ and since $q_i = -x_i$ wherever $m_i < \lambda_i$.
We have $\hat p_i - p_i = (1 - p_i) u_i / T_i = \omega_i u_i (1 + u_i)$ and $\theta_i \omega_i u_i = m_i q_i$, and hence
\begin{equation}\label{eq:values:2}
    G = \sum_i N_i + \E \sum_i \theta_i \omega_i u_i^2 .
\end{equation}
The first sum accounts for expenditures on battlefields on which a player should spend nothing.
The second is quadratic in the displacements.
The utilities in \eqref{eq:values:13} are normalized differently, but only by factors of $1 + O(\epsilon)$.

A second nonnegative term appears when we differentiate the gains along the dynamics.
Let
\[
    P = \sum_i \frac{b_i}{S} = \sum_i T_i \hat p_i = 1 + \sum_i u_i , \qquad
    C = \sum_i \hat p_i , \qquad L_i = \frac{\hat p_i}{T_i} , \qquad L = \sum_i L_i ,
\]
and let $K = P L - 2 C + 1$.
By the Cauchy--Schwarz inequality, $K \ge (C - 1)^2$.
If $P > 0$, expanding the square gives
\begin{equation}\label{eq:values:K}
    K = \sum_i \frac{\hat p_i (P - T_i)^2}{P T_i} .
\end{equation}
Thus $K$ measures how much the totals $T_i$ differ between the active players.
We will use the identities
\begin{equation}\label{eq:values:identities}
    \sum_i [L_i (P - 1 - u_i) - \omega_i u_i] = P L - C - \sum_i \omega_i u_i = K + g ,
    \qquad g = \sum_i \frac{m_i q_i^2}{\theta_i S} .
\end{equation}
The first follows from $L_i T_i = \hat p_i$ and $\sum_i (\hat p_i - p_i) = C - 1$.
We will see that if all speeds and values are equal to one, then $-\dot G = \sum_i N_i + \E (K + g)$.

\subsubsection{No Player Has Almost the Entire Budget}\label{app:values:moderate}

In this part, we suppose that $B_i \le 1 - \eta$ for every player, and $\epsilon$ can depend on $\eta$.
We first show that the profile is close to the equilibrium if $G$ is small.
We then transform the marginal utilities and show that the Nash gap of the resulting game decreases exponentially.

\paragraph{A small gain implies that the profile is close to the equilibrium.}
Suppose that $G \le \eta / 8$.
We first show that $\lambda_i \ge c_\eta$ for every player.
If player $i$ spends $B_i$ on every battlefield, Jensen's inequality bounds her utility from below by $(1 - D \epsilon) B_i$, so $M_i \ge (1 - D \epsilon) B_i$.
Since $\sum_i M_i \le 1 + D \epsilon + G$, it follows that $M_i \le B_i + G + D \epsilon$.
On the other hand, $\hat p_i = (1 - \sqrt{\lambda_i s_i / \theta_i})_+$ and $\E s_i = 1 - B_i$, so the Cauchy--Schwarz inequality gives
\[
    1 - \frac{M_i}{1 - D \epsilon} \le \sqrt{\frac{\lambda_i (1 - B_i)}{1 - D \epsilon}} .
\]
For sufficiently small $\epsilon$, the left side is at least $\eta / 2$, which proves the lower bound on $\lambda_i$.
Consequently, $m_i \ge c_\eta / (1 + S)$ on every battlefield, including those on which player $i$ is not active.

Let $\Delta x_i = x_i - x_i^\star$ and $\Delta s_i = s_i - (1 - x_i^\star)$.
We claim that
\begin{equation}\label{eq:values:3}
    \E \frac{(S - 1)^2 + \sum_i [(b_i - x_i^\star)^2 + \Delta x_i^2 + q_i^2]}{(1 + S)^2}
    \le D_\eta G .
\end{equation}
We deduce this from the following inequality, which holds at every profile:
\begin{equation}\label{eq:values:4}
\begin{split}
    G \ge{}& \E \sum_i \left[\bar\theta_i x_i^\star \frac{\Delta s_i^2}{s_i + x_i^\star}
        + m_i \frac{(b_i - x_i^\star)^2}{s_i + x_i^\star}\right] \\
    &+ \E \left[(S - 1) \sum_i (\bar\theta_i - 1) (p_i - x_i^\star)\right] .
\end{split}
\end{equation}

To prove \eqref{eq:values:4}, we compare each best response with the equilibrium expenditure $x_i^\star$ using the identity
\begin{equation}\label{eq:values:compare}
    \theta_i \left[\hat p_i - \frac{x_i^\star}{s_i + x_i^\star}\right]
    = m_i (b_i - x_i^\star) + m_i \frac{(b_i - x_i^\star)^2}{s_i + x_i^\star} .
\end{equation}
The expectation of the first term on the right is nonnegative by the optimality of $b_i$.
It remains to bound $\E \sum_i \theta_i [x_i^\star / (s_i + x_i^\star) - p_i]$ from below.
Replacing $\theta_i$ by $\bar\theta_i$ does not increase this expression, since $\theta_i < \bar\theta_i$ only if $x_i^\star = 0$.
We then expand the fraction around $s_i + x_i^\star = 1$ and use
\[
    p_i - x_i^\star = \Delta x_i - x_i^\star (S - 1) - (S - 1) (p_i - x_i^\star) .
\]
The linear terms sum to $-\E \sum_i (1 - B_i) \Delta x_i = 0$, and the remaining terms are those in \eqref{eq:values:4}.

Let $W$ be the first expectation on the right side of \eqref{eq:values:4} plus $\E g$.
We first show that the left side of \eqref{eq:values:3} is at most $D_\eta W$.
The terms with $b_i - x_i^\star$ and $q_i$ are bounded by the lower bound on $m_i$ and by the formula for $g$ in \eqref{eq:values:identities}, and they also bound the terms with $\Delta x_i$.
Since $S - 1 = \Delta s_i + \Delta x_i$ for every player and $\sum_i x_i^\star = 1$, we have $(S - 1)^2 \le 2 \sum_i x_i^\star (\Delta s_i^2 + \Delta x_i^2)$, which bounds the remaining term.
Moreover, $\E[\mathbf 1_{\{S > 4 / \eta\}} S] \le D_\eta W$.
Indeed, on such battlefields, $\sum_i x_i^\star s_i \ge \eta S / 2$, so $\sum_i x_i^\star \Delta s_i \ge \eta S / 4$, and the first term in $W$ is at least a constant times $S$, since $s_i + x_i^\star \le 1 + S$.

We now bound the last expectation in \eqref{eq:values:4}.
By \eqref{eq:values:1} and the Cauchy--Schwarz inequality, the integrand is at most $D_\eta \sqrt\epsilon \, |S - 1| \cdot \|p - x^\star\|_2$.
For $S < 1 / 2$ and $S > 4 / \eta$, we use $\|p - x^\star\|_2 \le 2$, and in between, we use $\|p - x^\star\|_2 \le 2 (\|\Delta x\|_2 + |S - 1|)$.
With the bounds above, the absolute value of the expectation is therefore at most $D_\eta \sqrt\epsilon \, W$.
Together with \eqref{eq:values:2}, inequality~\eqref{eq:values:4} thus implies $W \le D G + D_\eta \sqrt\epsilon \, W$.
For sufficiently small $\epsilon$, this proves \eqref{eq:values:3}.
In particular, $G = 0$ only at the equilibrium that we fixed, so there is no other equilibrium.

\paragraph{Transforming the marginal utilities.}
We apply the same strictly increasing function $F$ to all marginal utilities, which does not change the best responses.
Near $m = 1$, we choose $F'(m) = 1 / m$, so $F$ differs from the logarithm only by a constant there.
Multiplying a marginal utility by $\theta_i$ then adds a constant, which disappears when we differentiate.
Away from $m = 1$, we choose $F(m) = m$.
We also impose a condition on an integral of $F'$, which we need to control how a player's transformed utility depends on her opponents' expenditures if these are small.

Let $\sigma \in (0, 1 / 16)$ be a small number.
We will choose $\epsilon$ after fixing $\sigma$.
There is a smooth function $\rho$ that vanishes outside $[1 / 2, 2]$ and satisfies
\begin{equation}\label{eq:values:5}
\begin{gathered}
    \|\rho'\|_\infty \le D \sigma , \qquad \|\rho''\|_\infty \le D , \qquad
    1 + \rho'(m) = \frac1m \quad\text{if } |m - 1| \le \sigma , \\
    \int_0^\infty \rho'(m) m^{-1/2} \dd m = 0 .
\end{gathered}
\end{equation}
To construct it, we multiply $1 / m - 1$ by a smooth cutoff function that is one for $|m - 1| \le \sigma$ and zero for $|m - 1| \ge 2 \sigma$, which we obtain by rescaling a fixed function.
We then add multiples of two fixed nonnegative smooth functions supported in $(1 / 2, 3 / 4)$ and $(3 / 2, 2)$ such that the integrals of the sum against $1$ and against $m^{-1/2}$ are zero.
This determines the two multiples, since $m^{-1/2}$ is strictly decreasing, and they are $O(\sigma^2)$.
Integrating the sum from zero gives $\rho$.

Let $F(m) = m + \rho(m)$, which is strictly increasing.
On each battlefield, we replace player $i$'s utility by
\[
    U_i(x, s) = \frac{\theta_i x}{s + x} + J_i(x, s) , \qquad
    J_i(x, s) = \int_0^x \rho\Big(\frac{\theta_i s}{(s + y)^2}\Big) \dd y ,
\]
where $x$ is her expenditure and $s$ that of her opponents.
Its derivative in $x$ is $F$ applied to the original marginal utility.
Since each player has a single budget constraint, the new game has the same best responses, including those with zero expenditures.

Let $\hat M_i = \E U_i(b_i, s_i)$ be the maximum utility in the new game, and let $\hat N_i = \E F(m_i) q_i$.
Since $F'$ differs from one by at most $D \sigma$, we have
\[
    (1 - D \sigma) N_i \le \hat N_i \le (1 + D \sigma) N_i .
\]
The same bounds hold for the gain $\hat G_i$ of player $i$ in the new game and her original gain $G_i$.
To see this, we write $G_i$ as $N_i$ plus an integral over the segment from $x_i$ to $b_i$ of the difference between the marginal utility and its value at $b_i$, and we use the analogous formula for $\hat G_i$.

We next bound $J_i$ and its derivatives.
We omit the index $i$ and let $t = s + x$ and $p = x / t$.
Then
\begin{equation}\label{eq:values:6}
    |J| \le D \sigma p , \qquad |J_x| \le D \sigma \frac{s}{t^2} , \qquad
    |J_s| \le D \sigma \frac pt + D \sigma \, \mathbf 1_{\{1 / 4 \le s \le 4, \, t > 2 s\}} .
\end{equation}
The first two bounds follow from $|\rho(m)| \le D \sigma m$.
For the third, note that the derivative of the integrand in $J$ with respect to $s$ is at most $D \sigma / (s + y)^2$ in absolute value.
If $t \le 2 s$, the bound follows by integrating from $0$ to $x$.
If $t > 2 s$ and $s > 4$, the integrand is zero for sufficiently small $\epsilon$, and if $t > 2 s$ and $1 / 4 \le s \le 4$, integrating over all $y$ gives the bound $D \sigma / s$.
Suppose finally that $t > 2 s$ and $s < 1 / 4$, so $\theta / s > 2$.
Then the integral of the derivative over all $y \ge 0$ is zero.
Indeed, with $m = \theta s / (s + y)^2$ as the variable of integration, it equals
\[
    \frac12 \sqrt{\frac\theta s} \int_0^{\theta / s} \rho'(m) m^{-1/2} \dd m
    - \int_0^{\theta / s} \rho'(m) \dd m = 0
\]
by \eqref{eq:values:5}.
We can therefore integrate from $x$ to infinity instead, which gives the bound $D \sigma / t \le 2 D \sigma p / t$.
This proves \eqref{eq:values:6}.

The last term in \eqref{eq:values:6} can often be absorbed into the first one.
At the current expenditures, this is possible whenever $1 / 4 \le S \le 4$, since then $t = S \le 4$.
At a best response, it is possible if $\lambda_i$ is bounded below.
Indeed, if $t_i > 2 s_i$, then player $i$ is active, and $t_i^2 = \theta_i s_i / \lambda_i$ is bounded for $s_i \le 4$.
In particular, if $G \le \eta / 8$, then
\begin{equation}\label{eq:values:7}
    |J_{i, s}(b_i, s_i)| \le D_\eta \sigma \frac{L_i}{S} .
\end{equation}
For general profiles, $|J_{i, s}(b_i, s_i)| \le D \sigma L_i / S + D \sigma \mathbf 1_{\{\lambda_i < 1 / 16\}}$.
At most $D (1 + G)$ players have $\lambda_i < 1 / 16$, since each of them has $M_i \ge c$ by the formula for $\hat p_i$, and $\sum_i M_i \le 1 + D \epsilon + G$.

\paragraph{The derivative of the transformed gain.}
Let $h$ be a smooth function with values in $[0, 1]$ that is one on $[1 / 2, 2]$ and zero outside $[1 / 4, 4]$, and let
\[
    \mathcal V = \sum_i a_i \hat M_i - \E h(S) \left[\sum_i a_i U_i(x_i, s_i) - 1\right] .
\]
If $h$ were equal to one everywhere, $\mathcal V - 1$ would be the sum of the gains in the new game, weighted by the speeds.
We include the factor $h$ since the current utilities can change rapidly on battlefields with little spending.
On these battlefields, we replace the sum of the current utilities by one, which is a good approximation since all speeds and values are close to one.

By the envelope theorem, $-\dot{\mathcal V} = \sum_i a_i^2 \hat N_i + \E \hat Q$, where
\begin{equation}\label{eq:values:8}
\begin{split}
    \hat Q ={}& -\sum_i a_i U_{i, s}(b_i, s_i) S (Z - a_i u_i) - \sum_i a_i^2 F(m_i) S u_i \\
    &+ h(S) \sum_i a_i \big[U_{i, x}(x_i, s_i) S a_i u_i + U_{i, s}(x_i, s_i) S (Z - a_i u_i)\big] \\
    &+ S h'(S) Z \left[\sum_i a_i U_i(x_i, s_i) - 1\right] .
\end{split}
\end{equation}
Consider what happens if we replace $a_i$ and $\theta_i$ by one and $J_i$ by zero in this expression while keeping the expenditures and the best responses fixed.
The last two lines then vanish, since the winning probabilities sum to one, and the first line equals $K + g$ by \eqref{eq:values:identities}.
We claim that for $G \le \eta / 8$, the error from this replacement satisfies
\begin{equation}\label{eq:values:9}
    |\hat Q - (K + g)| \le D_\eta (\sigma + \epsilon)
    \big(1 + K + g + P \mathbf 1_{\{1 / 4 \le S \le 4\}}\big) .
\end{equation}

For the first line of \eqref{eq:values:8}, we use \eqref{eq:values:7}.
The error is at most $D_\eta (\sigma + \epsilon)$ times
\[
    \sum_i L_i \sum_{j \ne i} |u_j| + \sum_i \omega_i |u_i| \le P L + 2 C + 1 + g .
\]
To see this, note that $|u_j| \le b_j / S + p_j$, so the first sum is at most $P L + \sum_i L_i (1 - p_i) \le P L + C$.
In the second sum, $\omega_i u_i \le \hat p_i$ if $u_i \ge 0$, and $\omega_i |u_i| \le |u_i| + \omega_i u_i^2 \le p_i + \omega_i u_i^2$ if $u_i < 0$.
Since $C \le 1 + \sqrt K$ and $P L = K + 2 C - 1$, the right side is at most $D (1 + K + g)$.
For the second and third lines, we use \eqref{eq:values:6} at the current expenditures together with $\sum_i p_i = 1$, $\sum_i |u_i| \le P + 1$, and $|Z| \le 2 (P + 1)$.
This proves \eqref{eq:values:9}.

For general profiles, the bound after \eqref{eq:values:7} adds an error of at most $D \sigma (1 + G) S (P + 1)$.
Its expectation is at most $2 D \sigma (1 + G)$, since $\E S P = \sum_i \E b_i = 1$.
Moreover, $\E P \mathbf 1_{\{1 / 4 \le S \le 4\}} \le 4$.
By \eqref{eq:values:2} and the bounds on $\hat N_i$, it follows that $-\dot{\mathcal V} \ge c G$ whenever $G \ge \eta / 8$, provided that $\sigma$ and $\epsilon$ are sufficiently small depending on $\eta$.

\paragraph{The derivative near the equilibrium.}
Suppose now that $G < \eta / 8$.
Let $\kappa > 0$ be a small number that depends only on $\eta$ and that we fix before $\sigma$.
We say that a battlefield is \emph{close to equilibrium} if the fraction in \eqref{eq:values:3} is at most $\kappa^2$ there.
On such a battlefield, $S = 1 + O(\kappa)$, $\|u\|_2 = O(\kappa)$, and $\|p - x^\star\|_2 = O(\kappa)$, so $h = 1$ and $h' = 0$.
Let $z_i = a_i u_i$, and let
\begin{align*}
    \mu_i &= \frac{\theta_i}{u_i} \int_1^{T_i} F'\Big(\frac{\theta_i (1 - p_i)}{S y^2}\Big) \frac{\dd y}{y^2} , \\
    \delta_i &= \frac{\theta_i}{u_i} \int_1^{T_i} F'\Big(\frac{\theta_i (1 - p_i)}{S y^2}\Big)
        \Big(\frac{2 (1 - p_i)}{y} - 1\Big) \frac{\dd y}{y^2} ,
\end{align*}
which we extend continuously to $u_i = 0$.
Then \eqref{eq:values:8} becomes
\begin{equation}\label{eq:values:10}
    \hat Q = \sum_i \mu_i z_i^2 + Z \sum_i \delta_i z_i .
\end{equation}
Indeed, the terms with $U_{i, x}$ and $F(m_i)$ in \eqref{eq:values:8} combine to the difference between the marginal utilities at $x_i$ and at $b_i$.
Integrating the derivative of the marginal utility between these two expenditures gives the coefficient $\mu_i + \delta_i$ of $z_i^2$.
In the same way, the difference of the two derivatives $U_{i, s}$ gives $\delta_i z_i (Z - z_i)$.

If $F$ were the identity and the displacements were small, $\mu_i$ would be close to one and $\delta_i$ close to $1 - 2 p_i$.
We now make this precise.
Let $\delta_i^{(0)}$ be the integral that defines $\delta_i$ with $\theta_i$ replaced by one, and let $\varphi(S) = F'(1 / S)$.
Then
\[
\begin{gathered}
    \mu_i = 1 + O(\kappa + \sigma + \epsilon) , \qquad
    |\delta_i - \delta_i^{(0)}| \le D \epsilon , \\
    \delta_i^{(0)} = \varphi(S) - 2 p_i + e_i , \qquad
    \|e\|_2 \le D (\kappa + \sqrt\sigma) .
\end{gathered}
\]
The first two bounds follow from \eqref{eq:values:5}.
For the last one, we replace the integrand by its value at $y = 1$, which causes an error of $O(|u_i|)$.
We then use
\[
    |F'((1 - p_i) / S) - F'(1 / S)| \le D \min\{p_i, \sigma\} , \qquad
    \sum_i \min\{p_i, \sigma\}^2 \le \sigma .
\]
The remaining term $2 p_i (\varphi(S) - 1)$ has the norm $O(\sigma)$.

By \eqref{eq:values:1}, $\|p\|_2^2 \le 1 - \eta + D_\eta (\sqrt\epsilon + \kappa)$.
If $\kappa$ is sufficiently small and then $\sigma$ and $\epsilon$ are sufficiently small, the Cauchy--Schwarz inequality therefore gives
\[
    \sum_i \mu_i z_i^2 + Z \sum_i \delta_i^{(0)} z_i \ge c_\eta \big(\|z\|_2^2 + Z^2\big) .
\]
Indeed, $\sum_i z_i = Z$, and the coefficient $2 \|p\|_2 + \|e\|_2$ of the mixed term $|Z| \cdot \|z\|_2$ is smaller than $2 \sqrt{\varphi(S) \min_i \mu_i}$ by a margin that depends only on $\eta$.
Replacing $\delta_i^{(0)}$ by $\delta_i$ causes an error of at most $D \epsilon |Z| \sum_i |z_i|$.
Since $u_i \ge -p_i$, we have $\sum_i |z_i| \le |Z| + 4$.
Therefore, on every battlefield that is close to equilibrium,
\begin{equation}\label{eq:values:12}
    \hat Q \ge c_\eta g - D_\eta \epsilon^2 .
\end{equation}

The error $\epsilon^2$ disappears if the battlefield is even closer to equilibrium.
Suppose that the fraction in \eqref{eq:values:3} is at most $c_0^2 \sigma^2$ for a sufficiently small absolute constant $c_0 > 0$, and that $\epsilon$ is small compared with $\sigma$.
Then $\delta_i = \delta_i^{(0)}$ whenever $p_i \le \sigma / 4$.
Indeed, the arguments of $F'$ in both integrals then stay in $[1 - \sigma, 1 + \sigma]$, where $F'(m) = 1 / m$ cancels the factor $\theta_i$.
At most $4 / \sigma$ players have $p_i > \sigma / 4$, so $\|\delta - \delta^{(0)}\|_2 \le D \epsilon / \sqrt\sigma$.
For sufficiently small $\epsilon$, the same argument as above gives $\hat Q \ge c_\eta g$ on these battlefields.

We now combine these estimates.
By \eqref{eq:values:3}, the other battlefields that are close to equilibrium have a total weight of at most $D_\eta G / \sigma^2$, and those that are not close to equilibrium have a total weight of at most $D_\eta G / \kappa^2$.
On the latter, we use \eqref{eq:values:9}.
If $1 / 4 \le S \le 4$, every active player has $T_i^2 = \theta_i (1 - p_i) / (\lambda_i S) \le D_\eta$, so $P \le D_\eta C \le D_\eta (1 + \sqrt K)$.
Together with \eqref{eq:values:2}, \eqref{eq:values:8}, and \eqref{eq:values:12}, this gives
\[
    -\dot{\mathcal V} \ge c_\eta G
    - D_\eta \left[\frac{\sigma + \epsilon}{\kappa^2} + \frac{\epsilon^2}{\sigma^2}\right] G .
\]
Choosing first $\kappa$, then $\sigma$, and then $\epsilon$ sufficiently small, we obtain $-\dot{\mathcal V} \ge c_\eta G$ at every profile.

Finally, we compare $\mathcal V - 1$ with $G$.
By \eqref{eq:values:6}, $\mathcal V - 1$ differs from $\sum_i a_i \hat G_i$ by at most $D (\epsilon + \sigma) \E [1 - h(S)]$.
This expectation is at most $D_\eta G$, by \eqref{eq:values:3} if $G \le \eta / 8$ and trivially otherwise.
For sufficiently small $\sigma$ and $\epsilon$, we therefore have $G / 2 \le \mathcal V - 1 \le 2 G$.
Integrating the bound on $\dot{\mathcal V}$ now proves \eqref{eq:values:13} with constants that depend on $\eta$.
For a given game, \eqref{eq:values:3} then shows that the expenditures converge to the equilibrium.

\subsubsection{One Player Has Almost the Entire Budget}\label{app:values:large}

Now suppose that one player has the budget $1 - r$ for a small $r > 0$.
We give her the index $0$, and we refer to the others as the small players.
The estimates above do not suffice, since the curvature of the large player's utility at the equilibrium is only of order $r$.
We therefore need errors that are small compared with $r$.
The proof has two stages.
We first use the original gains to show that $G$ falls below $\gamma r / 8$ for a small constant $\gamma > 0$.
This comparison has an error of order $\epsilon r$, which can exceed $G$ later.
In the second stage, we therefore modify the gains such that the leading errors cancel.
For the small players, we use the function $F$ from \eqref{eq:values:5}.
For the large player, we modify a formula for her gain as a minimum over the multiplier, again using the logarithm, without changing her best response.

We take $\epsilon$ and $r$ sufficiently small throughout, and we start with the normalization that leads to \eqref{eq:values:1}.
The large player spends on every battlefield at the equilibrium, so $\theta_0 (1 - x_0^\star) = 1 - B_0 = r$.
Let
\[
    d^\star = 1 - x_0^\star = \sum_{i > 0} x_i^\star = \frac{r}{\theta_0} .
\]
Taking expectations gives $\E(1 / \theta_0) = 1$.
The last bound in \eqref{eq:values:1} depends on $\eta$, but now all other equilibrium probabilities are $O(r)$, and we have
\begin{equation}\label{eq:values:14}
    \max_i |\bar\theta_i - 1| \le D \epsilon , \qquad
    \sum_{i > 0} |\bar\theta_i - 1| \le D r , \qquad
    \sum_{i > 0} (\bar\theta_i - 1)^2 \le D \epsilon r .
\end{equation}

\paragraph{Bounds for the multipliers.}
Let $\beta = 1 - \hat p_0$, $d = 1 - p_0 = \sum_{i > 0} p_i$, $T = T_0$, $u = u_0$, $s = s_0 = S d$, and $\lambda = \lambda_0$.
Then $d = T \beta$.
For the small players, let
\[
    C_{\rm s} = \sum_{i > 0} \hat p_i , \qquad
    P_{\rm s} = \sum_{i > 0} T_i \hat p_i = \sum_{i > 0} \frac{b_i}{S} , \qquad
    Y = \sum_{i > 0} a_i u_i .
\]
Then $P = T - d + P_{\rm s}$.
The large player contributes $g_0 = \omega_0 u^2 = d (1 - 1 / T)^2$ to $g$.

Suppose that $G \le \gamma r$ for a sufficiently small absolute constant $\gamma > 0$.
Then
\begin{equation}\label{eq:values:15}
    c r \le \lambda \le D r , \qquad \lambda_i \ge \frac{9}{10} \quad (i > 0) .
\end{equation}
The upper bound on $\lambda$ follows from $1 = \E t_0 \le r + D \sqrt{r / \lambda}$.
For the other bounds, we test constant allocations, which gives $M_i \ge (1 - D \epsilon) B_i$ for every player.
For the large player, writing her winning probability as one minus that of her opponents gives more precisely
\begin{equation}\label{eq:values:trial}
    \E \theta_0 d \le \E \frac{\theta_0 s}{s + 1 - r} + G \le (1 + D \epsilon) \frac{r}{1 - r} + G .
\end{equation}
Using the gains of the small players, we also obtain
\[
    \E d \ge (1 - D \epsilon) r - D G , \qquad
    \E C_{\rm s} \le (1 + D \epsilon) (\E d + G) , \qquad
    c r \le \E \beta \le D r .
\]
For the bounds on $\beta$, note that $\E \theta_0 (d - \beta)$ is the gain of the large player and that $\E \theta_0 \beta$ is at most the first term on the right side of \eqref{eq:values:trial}.
Since $\beta \le \sqrt{\lambda s / \theta_0}$, the lower bound on $\E \beta$ implies the lower bound on $\lambda$.
Finally, every small player has $M_i = O(r)$, and the lower bound on $\lambda_i$ follows as in the proof of \eqref{eq:values:3}.

\paragraph{A small gain implies that the profile is close to the equilibrium.}
Let $W$ again be the first expectation on the right side of \eqref{eq:values:4} plus $\E g$.
If $G \le \gamma r$, then
\begin{equation}\label{eq:values:16}
    \E \big(\sqrt s - \sqrt{d^\star}\big)^2 + r \, \E \frac{(S - 1)^2}{1 + S} \le D W ,
    \qquad W \le D G .
\end{equation}

We begin with the first term.
We claim that $\E (\sqrt{\theta_0 s} - \sqrt\lambda)^2 \le D W$.
If $s \le 2$, the large player is active by \eqref{eq:values:15}, and her second term in \eqref{eq:values:4} is
\[
    \frac{\big(\sqrt{\theta_0 s} - \sqrt\lambda (s + x_0^\star)\big)^2}{s + x_0^\star} .
\]
Her first term in \eqref{eq:values:4} allows us to replace $s + x_0^\star$ by one in this expression.
If $s > 2$, her first term bounds $s$ directly.
This proves the claim.
Since $\E s = r$ and $\E(\lambda / \theta_0) = \lambda$, the reverse triangle inequality gives $(\sqrt\lambda - \sqrt r)^2 \le D W$.
Since $d^\star = r / \theta_0$, the bound on the first term in \eqref{eq:values:16} follows.

For the second term, the squares for the small players in \eqref{eq:values:4}, $\E g$, and \eqref{eq:values:15} give
\begin{equation}\label{eq:values:small}
    \E \sum_{i > 0} \frac{\Delta x_i^2}{(1 + S)^2} \le D W ,
\end{equation}
as in the proof of \eqref{eq:values:3}.
If $S \le 4$, we use $\Delta s_i = (S - 1) - \Delta x_i$ in the first terms for the small players in \eqref{eq:values:4}, whose weights $\bar\theta_i x_i^\star$ sum to a number of order $r$.
If $S > 4$ and $s \ge S / 4$, the bound on the first term in \eqref{eq:values:16} controls $S$.
If $S > 4$ and $s < S / 4$, every small player has $s_i \ge 3 S / 4$, and her first term in \eqref{eq:values:4} controls $x_i^\star S$.
This proves the bound on the second term in \eqref{eq:values:16}.

It remains to prove that $W \le D G$.
By \eqref{eq:values:2} and \eqref{eq:values:4}, it suffices to show that the last expectation in \eqref{eq:values:4} is at most $D \sqrt\epsilon \, W$ in absolute value.
For the battlefields with $1 / 2 \le S \le 4$, we have
\[
    \E \mathbf 1_{\{1 / 2 \le S \le 4\}} \left[\frac{(d - d^\star)^2}{d + r} + (d + r) (S - 1)^2\right] \le D W .
\]
For the second term, we use the second bound in \eqref{eq:values:16} if $s \le 8 r$ and the first one otherwise.
The bound on the first term follows by writing $d = s / S$.
These bounds control the term for the large player in the last expectation in \eqref{eq:values:4} up to a factor $D \epsilon$.
For the small players, we use \eqref{eq:values:14}, \eqref{eq:values:small}, and $\sum_{i > 0} (x_i^\star)^2 \le D r^2$, which gives the bound $D \sqrt\epsilon \, W$.

On the other battlefields, the absolute value of the integrand is at most $D \epsilon |S - 1| (d + r)$.
If $S > 4$, we use $s \le D [(\sqrt s - \sqrt{d^\star})^2 + r]$ and \eqref{eq:values:16}.
If $S < 1 / 2$, we use the inequality
\begin{equation}\label{eq:values:dbeta}
    d + \beta \le D (g_0 + r S) ,
\end{equation}
which holds on every battlefield.
Indeed, if $T \le 1 / 2$ or $T \ge 2$, we compare $d + \beta = d (1 + 1 / T)$ with $g_0$.
Otherwise, $d + \beta = \lambda S (T^2 + T) / \theta_0$ if the large player is active, and $\lambda S \ge \theta_0$ if she is not.
This proves \eqref{eq:values:16}.
In particular, there is again no other equilibrium.

\paragraph{Units of the large player's values.}
From now on, we normalize the large player's values to sum to one, use them as the probabilities of the battlefields, and divide the expenditures by them.
Thus $\E$ is the expectation with these new probabilities, and $\theta_0 = 1$.
We also rescale time such that the large player's speed is one, and we do not change the units of the small players' utilities.
We still write $G$ for the sum of the gains in the original utilities, which changes only by a factor of $1 + O(\epsilon)$.
Since the probabilities of the battlefields have changed by factors of $1 + O(\epsilon)$, the equilibrium totals are $1 + O(\epsilon)$.
The numbers $p_i$, $u_i$, $T_i$, $d$, and $\beta$ do not change, the small players' relative values are still $1 + O(\epsilon)$, and \eqref{eq:values:15} holds with other absolute constants.
We suppose that $G \le \gamma r$ in these units until we state otherwise.

We need two consequences of \eqref{eq:values:16} for battlefields that are not close to equilibrium.
First, for every fixed $\nu \in (0, 1 / 2]$ and sufficiently small $r$ and $\epsilon$ depending on $\nu$,
\begin{equation}\label{eq:values:17}
    \E \mathbf 1_{\{|S - 1| \ge \nu\}} [r (1 + S) + d + \beta + s + C_{\rm s}] \le D_\nu G .
\end{equation}
The bounds on $r (1 + S)$ and $s$ follow from \eqref{eq:values:16}, and that on $d + \beta$ from \eqref{eq:values:dbeta}.

To bound $C_{\rm s}$, let $\ell > 0$ be small compared with $\nu$.
We first consider the small players with $\lambda_i > 1 + \ell$ and show that their budgets sum to at most $D_\ell G$.
On battlefields with $|S - 1| \le \ell / 10$ and $d \le \ell / 10$, these players are not active and $\lambda_i - m_i \ge c \ell$, so $N_i = \E(\lambda_i - m_i) x_i$ controls their expenditures.
On the other battlefields, they spend at most $s$, whose expectation over these battlefields is at most $D_\ell G$ by \eqref{eq:values:16}.
By the bounds on their gains and on $d$, it follows that $\E \sum \hat p_i \le D_\ell G$, where the sum runs over these players.

Consider now the other small players.
By taking $r$ and $\epsilon$ sufficiently small, we can assume that $\lambda_i \ge 1 - \ell$ for them, as in \eqref{eq:values:15}.
If $p_i \ge \ell$, then $\hat p_i \le p_i / \ell$, and these terms are bounded by $d / \ell$.
If $p_i < \ell$ and $S \ge 1 + \nu$, the player is not active.
If $p_i < \ell$ and $S \le 1 - \nu$, being active implies $T_i^2 \ge 1 + c \nu$ and hence $\hat p_i \le D_\nu \omega_i u_i^2$.
This proves \eqref{eq:values:17}.

Second, let $\kappa \in (0, 1 / 4)$ be a sufficiently small absolute constant.
On battlefields with $1 / 2 \le S \le 2$ on which $|u| > \kappa$ or $P_{\rm s} > \kappa$, we have
\begin{equation}\label{eq:values:middle}
    C_{\rm s} + d + \beta \le D_\kappa (K + g) .
\end{equation}
If $K + g$ is bounded below by a constant that depends only on $\kappa$, this follows from $C_{\rm s} \le 1 + \sqrt K$ and $d + \beta \le 2$.
This is the case if $P = 0$, since then $K = 1$.
We can therefore assume that $P > 0$ and use \eqref{eq:values:K}.

Suppose first that $|u| > \kappa$.
Then $d + \beta \le D_\kappa g_0$.
If some small player is active with $|u_i| > \kappa / 4$, then $\omega_i u_i^2 \ge c \kappa^2$, so $g$ is bounded below.
Otherwise, all active small players have $|T_i - 1| \le \kappa / 4$.
If $|P - 1| \ge \kappa / 2$, then \eqref{eq:values:K} bounds the sum of their $\hat p_i$ by $D_\kappa K$.
If $|P - 1| < \kappa / 2$, then \eqref{eq:values:K} bounds $\hat p_0$ by $D_\kappa K$, and thus $1 = \hat p_0 + \beta \le D_\kappa (K + g)$.

Suppose now that $|u| \le \kappa$ and $P_{\rm s} > \kappa$.
Then the large player is active, since otherwise $\lambda S \ge 1$.
Hence $d = \lambda S T^2 = O(r)$, so $\hat p_0 \ge 1 / 2$ and $P - T = P_{\rm s} - d \ge \kappa / 2$ for sufficiently small $r$.
Then the term with $i = 0$ in \eqref{eq:values:K} is bounded below.
This proves \eqref{eq:values:middle}.

If $1 / 2 \le S \le 2$, every active small player has $T_i \le 3$ by \eqref{eq:values:15}, so $P_{\rm s} \le 3 C_{\rm s}$.

\paragraph{The first stage.}
As in \cref{app:values:moderate}, we subtract the current utilities only on some of the battlefields.
Let $h$ be the cutoff function used there, and let
\[
    H(S, d) = h(S) \chi_0(d / r) ,
\]
where $\chi_0$ is a smooth function with values in $[0, 1]$ that is one on $[0, k_0]$ and zero on $[2 k_0, \infty)$.
By \eqref{eq:values:15}, we can choose the absolute constant $k_0$ such that $H = 1$ if $1 / 2 \le S \le 2$ and $|u| \le 1 / 4$.
Let $\mathcal A$ be the set of battlefields with $1 / 4 \le S \le 4$ and $d \le 2 k_0 r$, which contains the support of $H$.
On $\mathcal A$, the number $T$ is bounded, and therefore $P_{\rm s} \le D C_{\rm s}$ and $d |Z| \le D (d + C_{\rm s})$.
Moreover, $|S H_S| + |d H_d| \le D \mathbf 1_{\mathcal A}$ and $\dot H = H_S S Z + H_d (Y - d Z)$.

For the small players, let $\hat G_i$ and $U_i$ be the gains and utilities after the transformation in \eqref{eq:values:5}, and let $G_0$ be the original gain of the large player.
Let
\[
    \mathcal V_1 = G_0 + \sum_{i > 0} a_i \hat G_i
        + \E (1 - H) \sum_{i > 0} [a_i U_i(x_i, s_i) - p_i] .
\]
By \eqref{eq:values:6}, the last term is at most $D (\epsilon + \sigma) \E (1 - H) d$ in absolute value.
By \eqref{eq:values:17} and since $d \le D g_0$ if $1 / 2 \le S \le 2$ and $H \ne 1$, it is at most $D (\epsilon + \sigma) G$.

We write $-\dot{\mathcal V}_1 = N_0 + \sum_{i > 0} a_i^2 \hat N_i + \E Q_1$.
On every battlefield,
\begin{equation}\label{eq:values:18}
    |Q_1 - (K + g)| \le D (\epsilon + \sigma) (K + g + C_{\rm s} + d + \beta) .
\end{equation}
To see this, note that $\sum_i p_i = 1$, so $\mathcal V_1$ is a constant plus the maximum utilities, weighted by the speeds, minus $\E H \sum_{i > 0} [a_i U_i(x_i, s_i) - p_i]$.
For the maximum utilities, we compare with unit speeds and values as in \eqref{eq:values:8}, using \eqref{eq:values:6}, \eqref{eq:values:7}, and the lower bound on the small players' multipliers.
Since $|u_j| \le u_j + 2 p_j$, we now have
\begin{align*}
    \sum_i L_i \sum_{j \ne i} |u_j|
    &\le P L - C + 2 \sum_i L_i (1 - p_i) \\
    &= K + C - 1 + 2 \sum_i \hat p_i (1 - \hat p_i)
    \le K + 3 C_{\rm s} + 2 \beta .
\end{align*}
The terms $\omega_i u_i$ of the large player do not cause an error, and for the small players $\sum_{i > 0} \omega_i |u_i| \le C_{\rm s} + d + g$, as in the proof of \eqref{eq:values:9}.
On the support of $H$, the other terms are bounded by $D (\epsilon + \sigma) (P_{\rm s} + d + d |Z|)$, and the same holds for the terms with the derivatives of $H$.
This proves \eqref{eq:values:18}.

Now let $G$ be arbitrary, and let $\mathcal V_0$ be the function that we obtain from $\mathcal V_1$ if we omit the transformation, i.e., if we set $\rho = 0$.
Then the only small factor in the errors is $\epsilon$, and we do not need bounds on the multipliers.
The bound corresponding to \eqref{eq:values:18} has the additional term $D \epsilon \mathbf 1_{\mathcal A} (P_{\rm s} + d |Z|)$, whose expectation is $O(\epsilon r)$, since the small players' budgets sum to $r$ and $d \le D r$ on $\mathcal A$.
The bounds on $\E d$, $\E C_{\rm s}$, and $\E \beta$ in the proof of \eqref{eq:values:15} are $O(r + G)$ for arbitrary $G$.
Consequently,
\begin{equation}\label{eq:values:19}
    |\mathcal V_0 - G| \le D \epsilon (r + G) , \qquad
    -\dot{\mathcal V}_0 \ge (1 - D \epsilon) G - D \epsilon r .
\end{equation}
Hence $G / r$ falls below any given constant if $\epsilon$ is sufficiently small.

\paragraph{Modifying the large player's gain.}
For the second stage, we need a more precise bound than \eqref{eq:values:18} for battlefields close to equilibrium.
For $\zeta > 0$, let $t_\zeta = \max\{s, \sqrt{s / \zeta}\}$ be the total after the large player's optimal choice if the multiplier of her budget constraint were $\zeta$, and let $T_\zeta = t_\zeta / S$ and $u_\zeta = T_\zeta - 1$.
Let
\[
    N(\zeta) = \max_{b \ge 0} \left[\frac{b}{s + b} - p_0 - \zeta (b - x_0)\right] ,
\]
which is defined separately for each battlefield.
Since $\partial_\zeta N = S - t_\zeta$, the minimum of $\E N(\zeta)$ over $\zeta$ is attained at $\zeta = \lambda$, and it equals $G_0$.
If $t_\zeta > s$, then $N(\zeta) = \zeta S u_\zeta^2$.
As a function of $s$ and $S$ for fixed $\zeta$, $N$ has the derivatives
\begin{equation}\label{eq:values:20}
    N_S = \zeta - \frac{s}{S^2} , \qquad
    N_s = \frac1S - \frac{t_\zeta - s}{t_\zeta^2} - \zeta .
\end{equation}

If $t_\zeta > s$, then $S N_s = 1 - 1 / T_\zeta$.
We replace $1 - 1 / T_\zeta$ by a multiple of $\log T_\zeta$ near $T_\zeta = 1$.
The reason is that our modification moves the minimizer from $\lambda$ to a slightly different number $\zeta$.
Since $T_\zeta = T_\lambda \sqrt{\lambda / \zeta}$ when both totals exceed $s$, this move adds a constant to $\log T_\zeta$, and such a constant cancels because of the budget constraint.

We choose a small absolute constant $\kappa > 0$ and then a constant $\alpha > 0$ that is small compared with $\kappa$.
Let $\chi(S)$ be a smooth function with values in $[0, 1]$ that is one for $|S - 1| \le 1 / 4$ and zero for $|S - 1| \ge 1 / 3$.
Let $\xi(u_\zeta)$ be a smooth even function with values in $[0, 1]$ that is one for $|u_\zeta| \le c_0 \alpha$, zero for $|u_\zeta| \ge \alpha$, and satisfies
\[
    |u_\zeta \xi'(u_\zeta)| \le \frac{1}{10} , \qquad |u_\zeta^2 \xi''(u_\zeta)| \le D .
\]
Such a function exists for a sufficiently small constant $c_0 > 0$, since we can use a fixed smooth transition as a function of $\log(|u_\zeta| / \alpha)$.
Let
\[
    \psi(T) = T^2 \log T - \frac{T^2 - 1}{2} , \qquad \varphi(S) = F'(1 / S) ,
\]
and let
\begin{equation}\label{eq:values:21}
    \hat N(\zeta) = N(\zeta) + \chi(S) \xi(u_\zeta) \zeta S \big[\varphi(S) \psi(T_\zeta) - u_\zeta^2\big] .
\end{equation}
We only need $\zeta \in [\lambda / 2, 2 \lambda]$.
By \eqref{eq:values:15}, $t_\zeta > s$ on the support of the correction term for these $\zeta$, so this term is smooth.
Since $\psi'(T) = 2 T \log T$, we have $S \, \partial_s \hat N(\zeta) = \varphi(S) \log T_\zeta$ wherever $\chi = \xi = 1$.
On the support of $\chi$, we have $\varphi = 1 + O(\sigma)$ and $|\varphi'| \le D$, and $\varphi(S) = S$ if $|1 / S - 1| \le \sigma$.

Since $\psi(1 + u) = u^2 + u^3 / 3 + O(u^4)$, we have $\hat N(\zeta) = (1 + O(\alpha + \sigma)) N(\zeta)$.
Let $\zeta_*$ minimize $\E \hat N$ on this interval, and let $k = \sqrt{\zeta_* / \lambda}$.
We claim that this minimizer is unique and lies in the interior and that
\begin{equation}\label{eq:values:22}
    \hat G_0 := \E \hat N(\zeta_*) = (1 + O(\alpha + \sigma)) G_0 , \qquad
    |k - 1| \le D (\alpha + \sigma) \sqrt{G / r} .
\end{equation}
Since $\zeta \, \partial_\zeta u_\zeta = -T_\zeta / 2$, the bounds on $\xi$ show that the first and second derivatives of the correction term in $\zeta$ are at most $D (\alpha + \sigma) S |u_\zeta|$ and $D (\alpha + \sigma) S / \zeta$ in absolute value, provided that $\sigma$ is sufficiently small compared with $c_0 \alpha$.
The function $N$ is convex in $\zeta$ and has a continuous derivative.
Where $t_\zeta > s$, its second derivative is $t_\zeta / (2 \zeta)$.
On the battlefields with $|S - 1| \le 1 / 4$ and $|u| \le 1 / 4$, this is the case for all $\zeta$ in the interval by \eqref{eq:values:15}, and the second derivative is at least $c / r$.
If $\gamma$ is sufficiently small, these battlefields have a total weight of at least $1 / 2$, by \eqref{eq:values:17} and since $g_0 = \lambda S u^2$ if the large player is active.
On the other battlefields, the second derivative can fail to exist where $\zeta = 1 / s$, but the first derivative is still nondecreasing.
Hence if $\alpha$ and $\sigma$ are sufficiently small, the derivative of $\E \hat N$ increases on the interval at a rate of at least $c / r$, whereas its value at $\lambda$ is at most $D (\alpha + \sigma) \sqrt{G / r}$ in absolute value.
This proves \eqref{eq:values:22}.
Since the minimizer is unique and lies in the interior, the envelope theorem applies to $\hat G_0$.

Let $\mathcal V_2$ be the function that we obtain from $\mathcal V_1$ if we replace $G_0$ by $\hat G_0$.
Then $G / 2 \le \mathcal V_2 \le 2 G$ if $G \le \gamma r$.
Since $\dot S = S Z$ and $\dot s = S Y$, we have $-\dot{\mathcal V}_2 = N_0 + \sum_{i > 0} a_i^2 \hat N_i + \E Q_2$ with
\begin{equation}\label{eq:values:23}
\begin{split}
    Q_2 ={}& Q_1 - S \big(\partial_S \hat N(\zeta_*) - \partial_S N(\lambda) - (\zeta_* - \lambda)\big) Z \\
    &- \big[S (\partial_s \hat N(\zeta_*) - \partial_s N(\lambda)) + S \log k\big] Y .
\end{split}
\end{equation}
Here we have added two terms whose expectations are zero, since $\zeta_* - \lambda$ and $\log k$ do not depend on the battlefield and $\E S Z = \E S Y = 0$.

\paragraph{Battlefields that are not central.}
We call a battlefield \emph{central} if $|S - 1| \le 1 / 4$, $|u| \le \kappa$, and $P_{\rm s} \le \kappa$.
On the other battlefields, we show that $Q_2$ is close to $K + g$.
We first show that
\begin{equation}\label{eq:values:24}
    \E \mathbf 1_{\rm other} \Big(C_{\rm s} + d + \beta + s + S |Y| + \frac{|Y|}{T}\Big)
    \le D_\kappa (G + \E \mathbf 1_{\rm other} K) ,
\end{equation}
where $\mathbf 1_{\rm other}$ is the indicator of the battlefields that are not central.
The first four terms are bounded by \eqref{eq:values:17} and \eqref{eq:values:middle}.
If a small player is active, then $t_i \le D$, so $S P_{\rm s} \le D C_{\rm s}$, which bounds the fifth term.

For the last term, suppose first that $\hat p_0 \ge 1 / 2$.
Then $L_0 \ge 1 / (2 T)$, and the bound on $L_0 \sum_{i > 0} |u_i|$ from the proof of \eqref{eq:values:18} suffices.
Suppose now that $\hat p_0 < 1 / 2$.
Then $\beta > 1 / 2$ and $T = d / \beta \le 2$.
If the large player is active, $\beta = \lambda S T$, and otherwise $\lambda s \ge 1$, so in both cases $S \ge c / r$.
A small player can be active only if her opponents' expenditure is bounded, so at most one of them is active, and then $d \ge 1 / 2$.
Hence $P_{\rm s} \le D d$, and the last term is at most $D d / T = D \beta$.
This proves \eqref{eq:values:24}.

We now bound the terms that we added in \eqref{eq:values:23}.
By \eqref{eq:values:20}, changing $\lambda$ to $\zeta_*$ in $N_S$ gives exactly the term $\zeta_* - \lambda$ that we subtract.
Changing $\lambda$ to $\zeta_*$ in $S N_s$ gives a difference of at most $D |k - 1| / T$ if the large player is active for both multipliers, and of at most $D |k - 1| (1 / T + \lambda S)$ in general.
The derivatives of the correction term in \eqref{eq:values:21} are at most $D (\alpha + \sigma) r$ in $S$ and $D (\alpha + \sigma)$ in $s$, since on its support, $d$ is of order $r$, $S$ is bounded away from zero, and $|u_\zeta| \le \alpha$.
If $\epsilon$, $\alpha$, and $\sigma$ are sufficiently small compared with $\kappa$, then \eqref{eq:values:17}, \eqref{eq:values:middle}, \eqref{eq:values:18}, and \eqref{eq:values:24} give
\begin{equation}\label{eq:values:25}
\begin{split}
    \E \mathbf 1_{\rm other} Q_2 \ge{}& \E \mathbf 1_{\rm other} (K + g) \\
    &- D_\kappa (\epsilon + \alpha + \sigma + |k - 1|) (G + \E \mathbf 1_{\rm other} K) .
\end{split}
\end{equation}

\paragraph{Central battlefields.}
On central battlefields, $H = \chi = 1$, and the derivatives of these functions vanish.
If $r$ is small compared with $\kappa$, all totals $T_i$ are within $D \kappa$ of one, since $p_i \le d = O(r)$ and $b_i / S \le P_{\rm s}$ for every small player.
Moreover, $d = \lambda S T^2$ is of order $r$.
For the small players, let $z_i = a_i u_i$, so $Y = \sum_{i > 0} z_i$ and $Z = u + Y$, and let $A = \sum_{i > 0} z_i^2$.
Let
\[
    \Psi(\zeta) = S \, \partial_s \hat N(\zeta) , \qquad
    \Upsilon = S \, \partial_S [\hat N(\zeta) - N(\zeta)]\big|_{\zeta = \zeta_*} .
\]
We claim that
\begin{equation}\label{eq:values:26}
\begin{split}
    Q_2 ={}& (1 + T) g_0 + (1 + T) \frac{d u Y}{T^2} + \sum_{i > 0} \mu_i z_i^2 + \varphi(S) Y^2 \\
    &+ \big[\varphi(S) u - \Psi(\zeta_*) - S \log k\big] Y
    + (u + Y) \sum_{i > 0} (\delta_i - \varphi(S)) z_i - \Upsilon (u + Y) .
\end{split}
\end{equation}
This follows from \eqref{eq:values:10}.
For the small players, $\mu_i$ and $\delta_i$ are the integrals defined there.
For the large player, $F$ is the identity, so the integrals are $1 / T$ and $(1 + T) d / T^2 - 1 / T$, and her terms in \eqref{eq:values:10} are
\[
    \frac{u^2}{T} + \Big[\frac{(1 + T) d}{T^2} - \frac1T\Big] u (u + Y) .
\]
By \eqref{eq:values:23}, we have to replace $u / T = S \, \partial_s N(\lambda)$ in the coefficient of $Y$ by $\Psi(\zeta_*) + S \log k$ and subtract $\Upsilon Z$.

The first four terms in \eqref{eq:values:26} are the main terms.
We first bound the coefficient of $Y$ in the second line for $\zeta_* = \lambda$.
Differentiating \eqref{eq:values:21} gives
\[
    \Psi(\lambda) = (1 - \xi(u)) \frac uT + \xi(u) \varphi(S) \log T
    + \frac{\xi'(u)}{2 T} \big[\varphi(S) \psi(T) - u^2\big] .
\]
We claim that if $\kappa$ is sufficiently small, $\alpha$ is small compared with $\kappa$, and $\sigma$ is small compared with $c_0 \alpha$, then
\begin{equation}\label{eq:values:27}
    0.3 u^2 \le \varphi(S) u - \Psi(\lambda) \le 1.25 u^2 .
\end{equation}
The difference in the middle is a weighted average of $u - u / T = u^2 / T$ and $\varphi(S) (u - \log T) = (1 / 2 + O(\kappa + \sigma)) u^2$, up to two errors.
The first error is $(1 - \xi) (\varphi(S) - 1) u$, which is at most $D \sigma u^2 / (c_0 \alpha)$ in absolute value.
The second is the term with $\xi'$, which is at most $\frac{1}{10} (\frac13 + O(\alpha) + D \sigma / (c_0 \alpha)) u^2 / (2 T)$.
This proves \eqref{eq:values:27}.

The bound~\eqref{eq:values:27} is useful if $Y > 0$.
If $Y < 0$, we use $Y \ge -(1 + D \epsilon) d$.
In both cases, the first term in \eqref{eq:values:26} and the term $[\varphi(S) u - \Psi(\lambda)] Y$ add up to at least $c (g_0 + u^2 P_{\rm s})$, since $P_{\rm s} \le D (\max\{Y, 0\} + d)$.
The second term in \eqref{eq:values:26} is at most $D \sqrt r \sqrt{g_0} \, |Y|$ in absolute value, and $\varphi(S)$ and every $\mu_i$ are at least $1 / 2$.
Differentiating \eqref{eq:values:21} for fixed $\zeta$ gives
\[
    |\Upsilon| \le D (\alpha + \sigma) r (|u| + |k - 1|) ,
\]
so the last term in \eqref{eq:values:26} is at most $D (\alpha + \sigma) (g_0 + Y^2 + r |k - 1|^2)$ in absolute value.
By \eqref{eq:values:22}, the expectation of $r |k - 1|^2$ is $O((\alpha + \sigma)^2 G)$.

It remains to bound the errors from the change of the multiplier and from the coefficients $\delta_i$ of the small players.
Let $c_1 > 0$ be a small absolute constant, and suppose first that
\begin{equation}\label{eq:values:28}
    |S - 1| \le c_1 \sigma , \qquad P_{\rm s} \le c_1 \sigma , \qquad |u| \le \frac{c_0 \alpha}{4} .
\end{equation}
Then $\Psi(\zeta_*) + S \log k = \Psi(\lambda)$ exactly, since $\xi = 1$ and $\varphi(S) = S$ for all multipliers between $\lambda$ and $\zeta_*$ if $\gamma$ is sufficiently small.
Moreover, $|\delta_i - \varphi(S)| \le D (p_i + |z_i|)$.
Indeed, all arguments of $F'$ in the integral for $\delta_i$ are within $\sigma$ of one if $r$ and $\epsilon$ are sufficiently small compared with $\sigma$, so the factor $\theta_i$ cancels.
Since $\sum_{i > 0} p_i = d$ and $|Y| \le D (P_{\rm s} + d)$, the corresponding term in \eqref{eq:values:26} is at most
\[
    D |u + Y| \big(d \sqrt A + A\big) \le D (\kappa + \sqrt r) (g_0 + Y^2 + A)
\]
in absolute value, which we can absorb into the main terms.

On central battlefields on which \eqref{eq:values:28} fails, there are two additional errors.
The coefficient of $Y$ changes by $O(|k - 1|)$, since the bounds on $\xi$ imply that the derivative of $\Psi$ with respect to $\log \zeta$ is bounded.
The bound on $|\delta_i - \varphi(S)|$ has the additional term $D \epsilon$.
Both errors are therefore at most $D (\epsilon + |k - 1|) (P_{\rm s} + d)$.
On these battlefields, the expectation of $P_{\rm s} + d$ is at most
\begin{equation}\label{eq:values:29}
    D_{\alpha, \sigma} \big(G + \E \mathbf 1_{\rm central} (Y^2 + u^2 P_{\rm s})\big) .
\end{equation}
Indeed, if $|S - 1| > c_1 \sigma$, we use \eqref{eq:values:17} and $P_{\rm s} \le 3 C_{\rm s}$.
If $P_{\rm s} > c_1 \sigma$, then $Y \ge P_{\rm s} / 2$ for sufficiently small $r$, and we use $Y^2$.
If $|u| > c_0 \alpha / 4$, we use $g_0 \ge c_\alpha d$ and $u^2 P_{\rm s}$.
By choosing first $\gamma$ and then $\epsilon$ sufficiently small, we can make $D (\epsilon + |k - 1|)$ times \eqref{eq:values:29} as small as we like compared with $G$ and the main terms.

\paragraph{The second stage and the conclusion.}
On central battlefields, $g \le D (g_0 + A)$.
Together with \eqref{eq:values:2}, \eqref{eq:values:23}, and \eqref{eq:values:25}, the estimates above give
\begin{equation}\label{eq:values:30}
    -\dot{\mathcal V}_2 \ge c G , \qquad \frac G2 \le \mathcal V_2 \le 2 G
    \qquad\text{if } G \le \gamma r .
\end{equation}
We choose the constants in the following order.
First, $\kappa$ is sufficiently small for the central battlefields, then $\alpha$ for \eqref{eq:values:25} and \eqref{eq:values:26}, and then $\sigma$ for \eqref{eq:values:25} and \eqref{eq:values:27}.
Next, we choose the upper bound on $r$, then $\gamma$ for \eqref{eq:values:22} and for the bound that uses \eqref{eq:values:29}, and finally $\epsilon$.
All of them are absolute constants.

If $G \ge \gamma r / 8$, then \eqref{eq:values:19} gives $-\dot{\mathcal V}_0 \ge G / 2$ and $G / 2 \le \mathcal V_0 \le 2 G$ for sufficiently small $\epsilon$.
Thus $\mathcal V_0$ decays exponentially until $G \le \gamma r / 8$ for the first time, which happens after a finite time.
From then on, \eqref{eq:values:30} keeps the trajectory in the region where $G < \gamma r$, and $\mathcal V_2$ decays exponentially.
Combining the two bounds proves \eqref{eq:values:13} with absolute constants if one player's budget is at least $1 - r_1$, where $r_1 > 0$ is a sufficiently small absolute constant.
For all other games, we apply \cref{app:values:moderate} with $\eta = r_1$.

In each given game, the expenditures converge to the equilibrium.
For the case of a large player, this follows from \eqref{eq:values:16} and \eqref{eq:values:small}.
This proves part~(i).

\subsubsection{Two Players with Arbitrary Speeds}\label{app:values:two}

To prove part~(ii), we use the approach for two players from \cref{sec:gap:social}.
A player's maximum utility depends only on her opponent's expenditures, so we can divide it by the opponent's speed.
We subtract from each maximum utility its linear approximation at the equilibrium, which makes it nonnegative.
If one player has a much smaller budget than the other, we have to replace one of the two terms by a variance.

\paragraph{The two maximum utilities.}
We use the normalization that leads to \eqref{eq:values:1}.
We number the players such that player~2 has the smaller budget $r \le 1 / 2$ and player~1 has the budget $1 - r$.
On one battlefield, let $x$ and $y$ be their current expenditures, $b$ and $c$ their best responses, and $X$ and $Y$ their expenditures at the equilibrium.
Then $X + Y = 1$, $\E X = 1 - r$, and $\E Y = r$.
Both players spend on every battlefield at the equilibrium, so their values are $V = r / Y$ and $W = (1 - r) / X$.
By \eqref{eq:values:1},
\begin{equation}\label{eq:values:41}
    |V - 1| \le D \epsilon , \qquad
    |Y - r| + |X - (1 - r)| + |W - 1| \le D \epsilon r .
\end{equation}

Let $u = \sqrt{y / Y}$ and $z = \sqrt{x / X}$.
The totals after unilateral best responses are
\[
    T = b + y = \max\Big\{y, \frac{u}{\alpha}\Big\} , \qquad
    U = c + x = \max\Big\{x, \frac{z}{\beta}\Big\} , \qquad
    \E T = \E U = 1 ,
\]
where $\alpha, \beta > 0$ do not depend on the battlefield.
In terms of the multipliers of the two players, $\alpha^2 = \lambda_1 / r$ and $\beta^2 = \lambda_2 / (1 - r)$, so $\alpha = \beta = 1$ at the equilibrium.
Let $P = b / T$ and $Q = c / U$ be the winning probabilities after unilateral best responses.

Player~1's maximum utility is $\E V P$.
As a function of $y$, it is convex and has the gradient $-V b / T^2$ by the envelope theorem.
Subtracting its linear approximation at $y = Y$, and proceeding in the same way for player~2, we obtain
\[
    L_1 = \E V [P - X + X (y - Y)] , \qquad
    L_2 = \E W [Q - Y + Y (x - X)] .
\]
Let $L = L_1 + L_2$.
We will use the bounds
\begin{equation}\label{eq:values:42}
\begin{split}
    L_1 &\ge \E \left[V X \frac{(y - Y)^2}{y + X} + r \alpha^2 \frac{(b - X)^2}{y + X}\right] , \\
    L_2 &\ge \E \left[W Y \frac{(x - X)^2}{x + Y} + (1 - r) \beta^2 \frac{(c - Y)^2}{x + Y}\right] .
\end{split}
\end{equation}
For $L_1$, the first term is the value of $\E V [P - X + X (y - Y)]$ if we replace the best response $b$ by $X$.
The second term is a lower bound on the utility that player~1 gains by switching from $X$ to $b$.
To see this, we use the identity~\eqref{eq:values:compare}, in which the marginal utility at the best response is $m = \lambda_1 = r \alpha^2$ where $b > 0$.
Where $b = 0$, the marginal utility $V / y$ can be smaller than $r \alpha^2$.
The first-order term $\E m (b - X) = \E \mathbf 1_{\{b = 0\}} (r \alpha^2 - V / y) X$ compensates for this, since $X \ge X^2 / (y + X)$.
The proof for $L_2$ is identical.

\paragraph{The derivative.}
If the budgets are comparable, we use the function $L_2 / a_1 + L_1 / a_2$.
Its negative derivative is
\[
    -\E W \Big(Y - \frac{c}{U^2}\Big) (b - x) - \E V \Big(X - \frac{b}{T^2}\Big) (c - y) .
\]
Let $J$ be the expression that we obtain if we replace $V$ by $W$ in the second term.
We first compute $J$ and later bound the error.
Let
\[
    R_1 = \frac{b (c - y)^2}{T^2 (b + c)} , \qquad
    R_2 = \frac{c (b - x)^2}{U^2 (b + c)} , \qquad R = \E (R_1 + R_2) ,
\]
where we set $R_1 = R_2 = 1 / 2$ if $b = c = 0$.
Then
\begin{equation}\label{eq:values:43}
    J = L + \E W (R_1 + R_2) + \E (W - V) (P - X) (1 - T) .
\end{equation}
To prove this, we expand $1 / (b + c)$ around the totals $T$ and $U$, which gives
\[
    \frac{b (c - y)}{T^2} = P - \frac{b}{b + c} + R_1 , \qquad
    \frac{c (b - x)}{U^2} = Q - \frac{c}{b + c} + R_2
\]
if $b + c > 0$.
The sum of the two equations also holds if $b = c = 0$, with the fractions $b / (b + c)$ and $c / (b + c)$ summing to one.
Hence
\[
    J - \E W (R_1 + R_2) = \E W [P + Q - 1 - Y (b - x) - X (c - y)] .
\]
Since $W X$ and $V Y$ are constant, $\E W X (c - Y) = \E V Y (b - X) = 0$.
Together with $(P - X) (1 - T) = P - X + X (y - Y) - Y (b - X)$, this gives \eqref{eq:values:43}.

\paragraph{Bounds in terms of the maximum utilities.}
We have
\begin{equation}\label{eq:values:44}
    \alpha \le 3 , \qquad r \E (u - 1)^2 + r (\alpha - 1)^2 \le D L_1 , \qquad
    \E |(P - X) (1 - T)| \le D L_1 .
\end{equation}
The first bound follows from $1 - r = \E b \le \E u / \alpha$ and $\E u^2 = 1 + O(\epsilon)$.
For the others, we use that $\E Y (u^2 - 1) = 0$ gives
\[
    \frac{L_1}{r} = \E \big[u^2 - \min\{\alpha u, 1 / Y\}\big] .
\]
If $\alpha < 1 / 2$, it follows that $L_1 \ge r / 3$.
Whenever $L_1 \ge r / 3$, the second bound is immediate.
The third bound then follows from $\E (1 - P) \le \E Y \alpha u \le D r$, $\E T = 1$, and $\E (1 - P) T = \E y = r$.

Suppose now that $\alpha \ge 1 / 2$.
We bound the contributions of different battlefields to the expectations.
Where $y \le 4$, we have $r \E \mathbf 1_{\{y \le 4\}} (T - 1)^2 \le D L_1$ by \eqref{eq:values:42}, since $T - 1 = (b - X) + (y - Y)$.
Where $y > 4$, the first term in \eqref{eq:values:42} gives $\E \mathbf 1_{\{y > 4\}} (y + 1) \le D L_1$.
Where $b = 0$, we have $T = y \ge 1 / (Y \alpha^2)$.
To bound this from below, note that $b \le \max_y (\sqrt{y / Y} / \alpha - y) = 1 / (4 Y \alpha^2)$, so $\alpha^2 \le \E (1 / Y) / (4 (1 - r))$.
Hence $Y \alpha^2 \le 0.6$ for sufficiently small $\epsilon$, so $y \ge 5 / 3$ where $b = 0$, and
\begin{equation}\label{eq:values:inactive}
    \E \mathbf 1_{\{b = 0\}} (1 + y) \le D L_1 .
\end{equation}
Since $u = \alpha T$ where $b > 0$, these estimates give $r \E (u - \alpha)^2 \le D L_1$.
If we weight the battlefields with $Y / r$, then $u$ and $\alpha$ have the norms one and $\alpha$, so $r (\alpha - 1)^2 \le \E Y (u - \alpha)^2 \le D L_1$.
This proves the second bound in \eqref{eq:values:44}.

For the third bound, we have $|P - X| = Y |1 - \alpha^2 T| \le D r (|1 - \alpha| + |1 - T|)$ where $b > 0$.
There we also have $r \E \mathbf 1_{\{b > 0\}} (1 - T)^2 \le D L_1$, since $r T^2 \le D y$.
Where $b = 0$, we use $T = y$ and \eqref{eq:values:inactive}.
This proves \eqref{eq:values:44}.
In particular, \eqref{eq:values:43} implies $J \ge (1 - D \epsilon) (L + R)$.

If $L_2$ is at most a sufficiently small absolute constant, then
\begin{equation}\label{eq:values:45}
    \beta \ge \frac12 , \qquad c \le D , \qquad
    \E (c - Y)^2 \le D L_2 , \qquad \E |x - X| \le D \sqrt{L_2 / r} .
\end{equation}
The bound on $\beta$ follows from $L_2 / (1 - r) = \E [z^2 - \min\{\beta z, 1 / X\}]$ as above, and it implies $c \le 1 / (4 X \beta^2) \le D$.
For the third bound, we use the second term in \eqref{eq:values:42} if $x \le 4$.
If $x > 4$ and $c > 0$, we have $x \le 1 / (\beta^2 X) \le D$, and we can use the same term.
If $x > 4$ and $c = 0$, the first term in \eqref{eq:values:42} bounds $Y^2$.
The last bound follows from the first term in \eqref{eq:values:42} by the Cauchy--Schwarz inequality.

If $L_2 \le \gamma r$ for a sufficiently small absolute constant $\gamma > 0$, then
\begin{equation}\label{eq:values:46}
    |\beta - 1| \le D \sqrt{L_2 / r} , \qquad \E c (U - 1)^2 \le D L_2 .
\end{equation}
Let $h = \sqrt{L_2 / r}$.
The lower bound on $\beta$ follows from $\beta \ge \E z$ and \eqref{eq:values:45}.
For the upper bound, we use $W Q \ge (1 - r) \beta^2 c$, which holds on every battlefield and gives
\[
    (1 - r) r \beta^2 \le \E W Q = L_2 + \E W Y - \E W Y (x - X) \le r [1 + D (r + h + h^2)] .
\]
This suffices if $h$ exceeds a small fixed multiple of $r$.
Otherwise, by \eqref{eq:values:45}, there is a battlefield with $|x - X| + |c - Y| \le D h$, and $c > 0$ on it if the multiple is sufficiently small.
On this battlefield, $\beta = z / (x + c) = 1 + O(h)$, which proves the bound on $\beta$ in both cases.

For the second bound in \eqref{eq:values:46}, we consider only battlefields with $c > 0$, where $U \le D$, $x = X \beta^2 U^2$, and $c = U - X \beta^2 U^2$.
If $r \ge 1 / 20$, the first term in \eqref{eq:values:42} bounds $(x - X)^2$, and \eqref{eq:values:45} bounds $(c - Y)^2$.
If $r < 1 / 20$ and $U \ge 1 / 4$, we use the identity
\[
    c - Y = (U - 1) [1 - X (U + 1)] - X (\beta^2 - 1) U^2 .
\]
The expression in square brackets is bounded away from zero, so the claim follows from \eqref{eq:values:45}, $\E c = r$, and the bound on $\beta - 1$.
If $U < 1 / 4$, then $X - x$ is bounded away from zero for sufficiently small $\gamma$, $c \ge U / 2$, and $x + Y \le D (Y + (c - Y)^2)$.
Hence the expression whose expectation bounds $L_2$ in \eqref{eq:values:42} is at least a positive constant on these battlefields, so their probability is at most $D L_2$.
This proves \eqref{eq:values:46}.

\paragraph{Integrals with the factor $c - y$.}
To bound the error from replacing $V$ by $W$ in the derivative, we need estimates for integrals with the factor $c - y$.
They can be large where $T$ is small, and we first show that
\begin{equation}\label{eq:values:47}
    \E \mathbf 1_{\{T < 1 / 10\}} \frac{c + y}{T} \le D (L + R) .
\end{equation}
If $T < 1 / 10$, then $u \le \alpha T \le 0.3$, $y / T \le D r T$, and $b \ge T / 2$.
We distinguish the following cases.
\begin{itemize}
\item If $c \le 2 y$, we use $y / T \le D r$ and that the probability of $T < 1 / 10$ is at most $D L_1 / r$ by \eqref{eq:values:44}.
\item If $c \ge 2 y$ and $c \ge T$, then $R_1 \ge c / (16 T)$.
\item If $2 y < c < T$ and $x \ge 2 T$, then $|b - x| \ge x / 2$ and $U \le 3 x / 2$, so $R_2 \ge c / (D T)$.
\item If $2 y < c < T$ and $x < 2 T$, then $U \le 3 T$ and $c / T \le 3 Q$.
If $L_2 \ge \gamma r$, we use $\E Q \le D (L_2 + r) \le D L_2$, which follows from the definition of $L_2$.
If $L_2 < \gamma r$, then $U < 0.3$ and $x = X \beta^2 U^2$ with $\beta$ close to one by \eqref{eq:values:46}.
As in the proof of \eqref{eq:values:46}, the probability of this event is at most $D L_2$ by \eqref{eq:values:42}.
\end{itemize}
This proves \eqref{eq:values:47}.

Now let $d = |1 / T - 1|$ if $T \ge 1 / 10$ and $d = 0$ otherwise.
We claim that
\begin{equation}\label{eq:values:48}
    \E d |c - y| \le D \sqrt{r (L + R)} , \qquad
    \E d |c - y| \le \frac{D L}{\sqrt r} .
\end{equation}
Since $d \le D$ and $T = u / \alpha$ where $b > 0$, \eqref{eq:values:44} and \eqref{eq:values:inactive} give $\E d^2 \le D L_1 / r$.
For the second bound, suppose first that $L_2$ is so small that \eqref{eq:values:45} applies.
Then the Cauchy--Schwarz inequality bounds $\E d |c - Y|$.
Moreover, $\E d |y - Y| \le D L_1$, by the Cauchy--Schwarz inequality where $u \le 2$ and by \eqref{eq:values:44} where $u > 2$.
If $L_2$ is larger, we use $\E (c + y) = 2 r$.

For the first bound in \eqref{eq:values:48}, the last estimate suffices if $L \ge \gamma r$.
Otherwise, we show that
\[
    \E y d^2 \le D L_1 , \qquad \E c d^2 \le D (L + R) ,
\]
and apply the Cauchy--Schwarz inequality.
For the integral with $y$, we again distinguish $u \le 2$ and $u > 2$.
Where $c > 0$, the numbers $U$, $x$, and $c$ are bounded by \eqref{eq:values:45}.
We write $T - 1 = (b - x) + (y - c) + (U - 1)$ and use $d \le D \min\{1, |T - 1|\}$.
Since $b + c \le U + |b - x|$, we have $c \min\{1, (b - x)^2\} \le D R_2$.
For the term with $y - c$, we use \eqref{eq:values:42} and \eqref{eq:values:45}, distinguishing $y \le 4$ and $y > 4$, and for the term with $U - 1$, we use \eqref{eq:values:46}.
This proves \eqref{eq:values:48}.

\paragraph{Comparable budgets.}
Let $r_0 > 0$ be a small absolute constant that we choose below, and suppose that $r \ge r_0$.
We show that the negative derivative of $L_2 / a_1 + L_1 / a_2$ differs from $J$ by at most
\begin{equation}\label{eq:values:49}
    D \epsilon \, \E \Big|X - \frac{b}{T^2}\Big| \cdot |c - y| \le D_{r_0} \epsilon (L + R) .
\end{equation}
Where $T < 1 / 10$, we use \eqref{eq:values:47}.
Where $T \ge 1 / 10$, we have $|X - b / T^2| \le D [d + \min\{1, |y - Y|\}]$.
For the first term, we use \eqref{eq:values:48}.
For the second, we use \eqref{eq:values:42} and \eqref{eq:values:45} where $y \le 4$, and we use that $c$ is bounded and $\E \mathbf 1_{\{y > 4\}} (1 + y) \le D L_1$ otherwise.
If $L_2$ is not small enough for \eqref{eq:values:45}, we use $\E (c + y) = 2 r$.

\paragraph{Very different budgets.}
Suppose now that $r < r_0$.
In this case, \eqref{eq:values:49} is not sufficient, since its constant tends to infinity as the smaller budget tends to zero.
We therefore replace $L_1$ by a function whose gradient is closer to $W (X - b / T^2)$.
Let
\[
    \ell = \frac{\E Y u}{r} , \qquad \Psi = r (1 - \ell^2) , \qquad
    \mathcal V = \frac{L_2}{a_1} + \frac{\Psi}{a_2} .
\]
Since $\E Y u^2 = r$, the number $\Psi / r$ is the variance of $u$ if we weight the battlefields with $Y / r$.
Hence $0 < \ell \le 1$, and by \eqref{eq:values:44},
\[
    \frac12 \E Y (u - 1)^2 \le \Psi \le \E Y (u - 1)^2 \le D L_1 .
\]
Up to a constant, which does not matter since player~2's total expenditure is constant, the gradient of $\Psi$ with respect to $y$ is $1 - \ell / u$.

We first show that
\begin{equation}\label{eq:values:410}
    \Big|1 - \frac{\ell}{\alpha}\Big| \le D (\epsilon + r) \min\big\{1, \sqrt{L_1 / r}\big\} .
\end{equation}
Since $\E T = 1$, we have $\E u = \alpha (1 - \E (y - u / \alpha)_+)$, and the last expectation is at most $\E y = r$.
Moreover, $|\E u - \ell| \le D \epsilon \E u$ by \eqref{eq:values:41}.
This proves the bound without the square root.
If $L_1 / r$ is sufficiently small, then $\alpha \ge 1 / 2$ by \eqref{eq:values:44}, and
\[
    |\E u - \ell| = \Big|\E \Big(1 - \frac Yr\Big) (u - 1)\Big| \le D \epsilon \sqrt{L_1 / r} , \qquad
    \E \Big(y - \frac u\alpha\Big)_+ \le D L_1
\]
by \eqref{eq:values:44} and \eqref{eq:values:inactive}.
This proves \eqref{eq:values:410}.

We now compare the gradient $1 - \ell / u$ with $W (X - b / T^2)$.
Up to the constant $1 - \ell / \alpha$, which does not contribute since $\E (c - y) = 0$, their difference is
\[
\begin{split}
    \Big(W - \frac\ell\alpha\Big) \Big(\frac1T - 1\Big) &+ W Y (1 - \alpha^2) \\
    &+ \mathbf 1_{\{b = 0\}} \left[\frac{\ell}{\alpha T} - \frac\ell u + W \Big(Y \alpha^2 - \frac1T\Big)\right] .
\end{split}
\]
We multiply this difference by $c - y$ and take expectations.

For the first term, we use \eqref{eq:values:41}, \eqref{eq:values:47}, and \eqref{eq:values:410} where $T < 1 / 10$.
Where $T \ge 1 / 10$, we write $W - \ell / \alpha = (W - 1) + (1 - \ell / \alpha)$.
For $W - 1$, we use $|W - 1| \le D \epsilon r$ and the second bound in \eqref{eq:values:48}.
For $1 - \ell / \alpha$, we use \eqref{eq:values:410} and the first bound in \eqref{eq:values:48}, since $\sqrt{L_1 / r} \sqrt{r (L + R)} \le L + R$.
The contribution of the first term is therefore at most $D (\epsilon + r) (L + R)$ in absolute value.

For the second term, \eqref{eq:values:44}, \eqref{eq:values:45}, and $y = Y u^2$ give
\[
    |1 - \alpha^2| \le D \min\big\{1, \sqrt{L_1 / r}\big\} , \qquad
    \E |c - y| \le D \min\{r, \sqrt L\} ,
\]
so its contribution is at most $D \sqrt r \, L$.

In the third term, $b = 0$ implies $u \ge 1 / (Y \alpha)$ and $1 / T \le Y \alpha^2$, so the expression in square brackets is $O(r)$.
We have $\E \mathbf 1_{\{b = 0\}} (1 + y) \le D L_1$, by \eqref{eq:values:inactive} if $\alpha \ge 1 / 2$, and since $L_1 \ge r / 3$ and $y \ge 1 / (Y \alpha^2)$ otherwise.
The corresponding expectation with $c$ is at most $D L$, by \eqref{eq:values:45} if it applies and by $\E c = r$ otherwise.
Hence the contribution of the third term is at most $D r L$.

\paragraph{Conclusion.}
We choose $r_0$ so small that the errors for $r < r_0$ are at most $(L + R) / 4$, and we then choose $\epsilon$ sufficiently small for both cases.
With $\mathcal V = L_2 / a_1 + L_1 / a_2$ for $r \ge r_0$, we obtain in both cases
\[
    \dot{\mathcal V} \le -\frac12 (L + R) \le -c \min\{a_1, a_2\} \mathcal V .
\]
By \eqref{eq:values:42} and the lower bound on $\Psi$, $\mathcal V$ is at least a positive constant, which depends on the game, times the squared distance to the equilibrium.
Hence every trajectory converges to the equilibrium, which is therefore unique.
This proves part~(ii) and completes the proof of \cref{thm:values}, except for the claims that we prove in \cref{app:rates:values}.

\subsection{Proof of Theorem~\ref{thm:disagreement}}\label{app:thm:disagreement:proof}

\begin{proof}
We normalize both budgets to one, and each player's values such that they sum to one.
Let $v$ and $w$ be the players' vectors of values, $x$ and $y$ their expenditures, and $b$ and $c$ their best responses.
The maximum utilities $M_1(y)$ and $M_2(x)$ are at least $1 / 2$, since each player can copy the expenditures of the other.
As described in \cref{sec:budget:proportional}, we first bound these maximum utilities, then derive bounds on the expenditures, and finally compare two trajectories.

For two probability vectors $v$ and $w$, let $H(v, w) = \sum_j \sqrt{v_j w_j}$.
Since $\Gamma \le 2$ and both vectors sum to one, we have $1 / 2 \le v_j / w_j \le 2$.
Moreover,
\[
    H(v, w) \ge \frac{2 \Gamma^{1/4}}{1 + \sqrt\Gamma} > 0.985 .
\]
To see this, let $l$ and $u$ be the smallest and the largest of the numbers $\sqrt{v_j / w_j}$, so that $u / l = \sqrt\Gamma$.
Averaging $(\sqrt{v_j / w_j} - l) (u - \sqrt{v_j / w_j}) \ge 0$ with weights $w_j$ gives $(l + u) H(v, w) \ge 1 + l u \ge 2 \sqrt{l u}$.

\paragraph{The set $\Omega$.}
Let $\Omega$ be the union of the limit set of the trajectory and the set of Nash equilibria.
By \cref{lem:blotto:limits}, $\Omega$ is compact, and at every profile in $\Omega$ both players spend a positive amount on every battlefield.
Through every point of $\Omega$ passes a complete trajectory that stays in $\Omega$, and this trajectory is constant if the point is an equilibrium.
The best responses are locally Lipschitz continuous near $\Omega$, even where an optimal expenditure becomes zero.
Indeed, if $b_j = (d \sqrt{v_j y_j} - y_j)_+$, then the budget constraint $\sum_j b_j = 1$ gives
\[
    d = \min_{\varnothing \ne J \subseteq \{1, \ldots, m\}}
    \frac{1 + \sum_{j \in J} y_j}{\sum_{j \in J} \sqrt{v_j y_j}} ,
\]
where the minimum is attained by the set of battlefields with $b_j > 0$.

\paragraph{The gain over copying the opponent.}
We number the players such that $a_2 \le a_1$.
Consider a point of $\Omega$ that maximizes
\[
    \frac{M_1(y) - 1/2}{a_2} + \frac{M_2(x) - 1/2}{a_1}
\]
over $\Omega$.
At this point, the derivative along a complete trajectory in $\Omega$ is zero.
As in the proof for two players in \cref{sec:gap:social}, the denominators cancel the speeds.
Indeed, since the best responses are unique, the envelope theorem gives $\dot M_1 = \sum_j \partial_{y_j} u_1(b, y) \, \dot y_j$ with $\dot y_j = a_2 (c_j - y_j)$, where $u_1(x, y) = \sum_j v_j x_j / (x_j + y_j)$, and similarly for $M_2$.

We first consider a single battlefield and omit its index.
Let
\[
    p = \frac{b}{b + c} , \qquad p_1 = \frac{b}{b + y} , \qquad p_2 = \frac{c}{c + x} ,
\]
where $p = 1 / 2$ if $b = c = 0$.
Thus $p_1$ and $p_2$ are the players' winning probabilities after unilateral best responses, and $p$ is the first player's winning probability if both players move to their best responses.
The contribution of this battlefield to $\dot M_1 / a_2$ is
\[
    -\frac{v b (c - y)}{(b + y)^2}
    = v \left(p - p_1 - \frac{(p_1 - p)^2}{p}\right) ,
\]
where the last fraction is zero if $p = p_1 = 0$.
For the second player, we replace $v$, $p$, and $p_1$ by $w$, $1 - p$, and $p_2$.
At the maximizing point, the sum of all these contributions is zero, which gives
\begin{align*}
    L + R &= \sum_j (v_j - w_j) (p_j - 1 / 2) , \qquad L = M_1 + M_2 - 1 , \\
    R &= \sum_j \left(v_j \frac{(p_{1j} - p_j)^2}{p_j}
    + w_j \frac{(p_{2j} - 1 + p_j)^2}{1 - p_j}\right) .
\end{align*}

We now bound $L + R$ from below.
Since the budgets are equal, $y$ is feasible for the first player, so the optimality of $b$ gives $\sum_j v_j y_j (b_j - y_j) / (b_j + y_j)^2 \ge 0$.
Subtracting this sum from $M_1 - 1 / 2$ leaves $2 \sum_j v_j (p_{1j} - 1 / 2)^2$.
Thus $M_1 - 1 / 2$ is at least this sum, and the same argument applies to $M_2$.
We insert both bounds into $L + R$ and minimize the resulting quadratic function of each $p_{ij}$, which gives
\[
    L + R \ge \sum_j \left(\frac{2 v_j}{1 + 2 p_j} + \frac{2 w_j}{3 - 2 p_j}\right) (p_j - 1 / 2)^2
    \ge \frac12 \sum_j (\sqrt{v_j} + \sqrt{w_j})^2 (p_j - 1 / 2)^2 .
\]
On the other hand, we can factor $v_j - w_j = (\sqrt{v_j} - \sqrt{w_j}) (\sqrt{v_j} + \sqrt{w_j})$ in the formula for $L + R$.
Since $\sum_j (\sqrt{v_j} - \sqrt{w_j})^2 = 2 (1 - H(v, w))$, the Cauchy--Schwarz inequality then gives
\[
    L \le L + R \le 4 (1 - H(v, w)) < 0.06 .
\]
Since $a_2 \le a_1$, the maximum of the sum that we considered, multiplied by $a_2$, is at most the value of $L$ at the maximizing point.
At every point of $\Omega$, this sum multiplied by $a_2$ is at least $M_1 - 1 / 2$.
Thus $M_1 \le 0.56$ on $\Omega$.

\paragraph{Bounds on the expenditures.}
By \eqref{eq:blotto:response},
\[
    b_j = \big(2 C \sqrt{v_j y_j} - y_j\big)_+ , \qquad
    c_j = \big(2 D \sqrt{w_j x_j} - x_j\big)_+ ,
\]
where the Lagrange multipliers of the two budget constraints are $1 / (4 C^2)$ and $1 / (4 D^2)$.
We always have $b_j \le C^2 v_j$, and summing over $j$ gives $C \ge 1$.
Similarly, $D \ge 1$.

To bound $C$ from above, we use $v_j y_j / (b_j + y_j) \le (b_j + y_j) / (4 C^2)$, which holds with equality if $b_j > 0$.
Summing over $j$ gives $0.44 \le 1 - M_1 \le 1 / (2 C^2)$, so $C^2 \le 1 / 0.88$.
Hence $b_j \le v_j / 0.88$ on $\Omega$.
By \eqref{eq:average}, the first player's expenditures on a complete trajectory are averages of her past best responses, so $x_j \le v_j / 0.88$ on $\Omega$ and therefore $H(v, x) \ge \sqrt{0.88}$.

To bound $D$, we decompose the unit vectors $(\sqrt{w_j})_j$ and $(\sqrt{x_j})_j$ into their components parallel and orthogonal to the unit vector $(\sqrt{v_j})_j$.
This gives
\[
    H(w, x) \ge 0.985 \sqrt{0.88} - \sqrt{(1 - 0.985^2) \, 0.12} > 1 / 1.16 .
\]
Since $c_j \ge 2 D \sqrt{w_j x_j} - x_j$, summing over $j$ gives $1 \ge 2 D H(w, x) - 1$ and hence $D \le 1 / H(w, x)$.

Let $K = 1.16$.
We have shown that $C$ and $D$ are at most $K$ on $\Omega$.
Averaging the best responses again, we see that $X_j = \sqrt{x_j / v_j}$ and $Y_j = \sqrt{y_j / w_j}$ are at most $K$ as well.
In particular, $\sqrt{y_j / v_j} \le \sqrt2 K < 2 \le 2 C$, and similarly for the second player, so both best responses are positive on every battlefield.

For a lower bound, let $h > 0$ be the minimum of all $X_j$ and $Y_j$ over $\Omega$.
At a point where it is attained, the corresponding expenditure equals the best response, since its derivative along a complete trajectory is zero.
By symmetry, we can assume that $X_j = h$ at this point.
Let $u = \sqrt{y_j / v_j}$.
Then $h^2 = b_j / v_j = 2 C u - u^2 \ge u (2 - u)$, and $u$ lies between $h / \sqrt2$ and $\sqrt2 K$.
The function $u (2 - u)$ is concave, so its minimum on this interval is attained at an endpoint.
Hence
\[
    h^2 \ge \min\left\{\frac{h}{\sqrt2} \left(2 - \frac{h}{\sqrt2}\right) , \;
    \sqrt2 K (2 - \sqrt2 K)\right\} , \qquad\text{so}\quad h > 0.76 .
\]

\paragraph{Contraction.}
The bounds $0.76 \le X_j, Y_j \le K$ also hold on the convex hull of $\Omega$.
There both best responses are still positive on every battlefield, since $C, D \ge 1$.
The budget constraint therefore gives $C = 1 / H(v, y)$, and since $H(v, \cdot)$ is concave, $C \le K$ holds on the convex hull as well.
The same argument applies to $D$.

We measure differences between two expenditure vectors of a player by the Euclidean norm after dividing the coordinates by $\sqrt{v_j}$ for the first player and by $\sqrt{w_j}$ for the second.
In these coordinates, the derivative of $b$ with respect to $y$ for fixed $C$ is a diagonal matrix with the entries $C / Y_j - \sqrt{w_j / v_j}$.
The change in $C$ adds a multiple of the vector $(\sqrt{y_j})_j$, such that the result is orthogonal to $(\sqrt{v_j})_j$ because the budget is fixed.
Hence we compose the diagonal matrix with a projection along the first vector onto the orthogonal complement of the second.
The norm of this projection is $1 / H(v, y)$, since $H(v, y)$ is the cosine of the angle between the two vectors.
Therefore the derivatives of both best responses have norm at most
\[
    q = K \max\left\{\frac{K}{0.76} - \frac{1}{\sqrt2} , \; \sqrt2 - \frac1K\right\} < 1 .
\]

Consider two complete trajectories in $\Omega$, and let $d$ be the larger of the two distances between the first player's expenditures and between the second player's expenditures.
Integrating the derivative bound along the segment between the two profiles shows that the distance between the best responses of each player is at most $q d$.
Hence the upper right derivative of $d$ is at most $-\amin (1 - q) d$.
Since $\Omega$ is bounded and both trajectories are defined at all past times, letting the initial time tend to $-\infty$ gives $d = 0$.
Thus $\Omega$ consists of a single point, which is the unique Nash equilibrium, and the trajectory converges to it.
The exponential rates follow from \cref{prop:rates:disagreement}.
\end{proof}

\subsection{Logarithms of the Marginal Utilities}\label{app:blotto:log}

In the proofs of \cref{thm:small,thm:future:small,thm:shares} we use the game that we obtain by taking logarithms of the marginal utilities.
We now compute the derivative of its Nash gap and show that this gap controls the original gains and the rate of convergence near an equilibrium.

Let $S_j$ be the total expenditure on battlefield $j$, let $s_{ij} = S_j - x_{ij}$, and let $b_i$ be player $i$'s best response.
Let $t_{ij} = s_{ij} + b_{ij}$ be the total that results if only player $i$ moves to her best response.
We consider regular profiles, i.e., at least two players spend a positive amount on each battlefield, so every $s_{ij}$ is positive.
By \eqref{eq:blotto:response},
\begin{equation}\label{eq:agap:R1}
    t_{ij} = \max\big\{s_{ij}, c_i \sqrt{v_{ij} s_{ij}}\big\} , \qquad
    \sum_j t_{ij} = 1 , \qquad
    \dot x_{ij} = a_i (t_{ij} - S_j) ,
\end{equation}
where $1 / c_i^2$ is the Lagrange multiplier of player $i$'s budget constraint.
On a compact set of regular profiles, the $c_i$ are Lipschitz continuous functions of the profile, and so are the best responses.
Indeed, some $b_{ij}$ is at least $B_i / m$, so $\sum_j t_{ij}$ increases at a rate bounded away from zero as a function of $c_i$.

Suppose that a player spends $x$ on a battlefield that she values at $v$, and that her opponents spend $s > 0$ there.
In the new game, her utility from this battlefield is
\begin{equation}\label{eq:agap:log}
    U(x, s) = x \log(v s) - 2 \big[(s + x) \log(s + x) - s \log s - x\big] .
\end{equation}
Its derivative in $x$ is $\log(v s) - 2 \log(s + x)$, i.e., the logarithm of her original marginal utility $v s / (s + x)^2$.
In both games, a player's utility is strictly concave in her expenditures.
Hence her best response is the allocation at which her marginal utility is the same on all battlefields on which she spends and no larger on the others.
Taking logarithms preserves this condition, so the best responses and the trajectories are the same in both games.
Let $G_i$ be the gain of player $i$ in the new game, and let $G = \sum_i a_i G_i$.

\paragraph{The derivative of the Nash gap.}
We consider one battlefield and omit its index.
Let $p_i = x_i / S$ be the winning probabilities, and let
\[
    R_i = 1 - p_i , \qquad u_i = \frac{b_i - x_i}{S} , \qquad z_i = a_i u_i , \qquad Z = \sum_i z_i , \qquad
    \eta_i = \frac{p_i}{R_i} + 2 - \frac{2 \log(1 + u_i)}{u_i} ,
\]
where $\eta_i = p_i / R_i$ if $u_i = 0$.
Thus $\dot x_i = S z_i$ and $\dot S = S Z$.
We will use the bounds
\begin{equation}\label{eq:agap:eta}
    0 \le \eta_i \le \frac{\max\{x_i, b_i\}}{s_i} .
\end{equation}
To prove them, we write
\[
    2 - \frac{2 \log(1 + u)}{u} = 2 \int_0^1 \frac{\theta u}{1 + \theta u} \dd \theta .
\]
If $u_i \ge 0$, this expression is between zero and $u_i$, and $p_i / R_i + u_i \le b_i / s_i$.
If $u_i < 0$, it is between $u_i / R_i$ and zero, since $u_i \ge -p_i$, so $\eta_i$ is between zero and $p_i / R_i = x_i / s_i$.

Let $\mu_{ij} = \log(v_{ij} s_{ij}) - 2 \log t_{ij}$ be player $i$'s marginal utility in the new game at her best response, and let $N_i = \sum_j \mu_{ij} (b_{ij} - x_{ij})$, which is nonnegative by optimality.
At almost every time, we have
\begin{equation}\label{eq:agap:L3}
    -\dot G = \sum_i a_i^2 N_i
    + \sum_j S_j \Big[\sum_i \frac{z_i^2}{R_i} + Z^2 - Z \sum_i \eta_i z_i\Big]_j ,
\end{equation}
where the expression in brackets is evaluated on battlefield $j$.
To see this, we use the envelope theorem for the maximum utilities.
The derivative of $U$ in the player's own expenditure at the current profile exceeds $\mu_{ij}$ by $2 \log(1 + u_i)$.
The derivative of $U$ in $s$ at the best response exceeds the one at the current expenditure by $u_i / R_i - 2 \log(1 + u_i)$, and $\dot s_i = S (Z - z_i)$.
Thus each battlefield contributes $S$ times
\[
    \sum_i \Big[2 a_i z_i \log(1 + u_i) - a_i \Big(\frac{u_i}{R_i} - 2 \log(1 + u_i)\Big) (Z - z_i)\Big]
    = \sum_i \frac{z_i^2}{R_i} + Z^2 - Z \sum_i \eta_i z_i
\]
to $-\dot G - \sum_i a_i^2 N_i$.

\paragraph{Comparing two equilibria.}
Let
\[
    F_{ij} = 2 \log S_j - \log s_{ij} - \log v_{ij}
\]
be the negative marginal utilities in the new game.
We compute the quadratic form of the derivative of $F$.
Consider one battlefield, let $\xi_i$ be changes in the players' expenditures on it, and let $\Xi = \sum_i \xi_i$ and $\delta_i = 1 / (2 R_i)$.
Then
\begin{align}
    \frac S2 \sum_i \xi_i \, D F_i[\xi]
    &= \sum_i \delta_i \xi_i^2 + \Xi \sum_i (1 - \delta_i) \xi_i \notag\\
    &= \frac12 \sum_i \xi_i^2 + \sum_i p_i \delta_i \Big(\xi_i - \frac\Xi2\Big)^2
    + \Big(\frac12 - \frac14 \sum_i p_i \delta_i\Big) \Xi^2 . \label{eq:agap:R2}
\end{align}
In particular, this form is positive definite if $\sum_i p_i / (1 - p_i) \le 4$.

\begin{lemma}\label[lemma]{lem:blotto:log}
Consider Lottery Blotto with any positive speeds.
\begin{enumerate}[label=(\roman*)]
\item On every compact set of regular profiles, each player's gain in the new game is bounded above and below by positive constants times her original gain.
\item Let $\bar x$ be a Nash equilibrium with winning probabilities $q_{ij}$, and suppose that $\sum_i q_{ij} / (1 - q_{ij}) < 4$ for every battlefield $j$.
Then $\bar x$ is locally attracting.
Moreover, along every trajectory that converges to $\bar x$, the distance to $\bar x$ is $O(e^{-\amin t / 2})$ and the Nash gap is $O(e^{-\amin t})$.
\end{enumerate}
\end{lemma}

\begin{proof}
For part~(i), we write the gain of a player in either game as the sum of the linear terms in the expansion at her best response and a remainder.
In both games, the second derivatives of her utility in her own expenditures are bounded above and below by negative constants.
Hence both remainders are comparable to $\|b_i - x_i\|^2$.
Let $\lambda_i$ be the original Lagrange multiplier.
Since $\sum_j (b_{ij} - x_{ij}) = 0$, the linear terms sum to $\sum_j (\lambda_i - m_{ij}) x_{ij}$ in the original game, where $m_{ij} \le \lambda_i$ is the marginal utility at the best response, and only battlefields with $b_{ij} = 0$ contribute.
In the new game, we obtain the same sum with $\log \lambda_i - \log m_{ij}$ in place of $\lambda_i - m_{ij}$.
The two differences are comparable by the mean value theorem, since $\lambda_i$ and $m_{ij}$ lie in a compact set of positive numbers.

For part~(ii), we first show that no other equilibrium is close to $\bar x$.
By \eqref{eq:agap:R2} and continuity, $F$ is strictly monotone in a neighborhood of $\bar x$.
At two equilibria in this neighborhood, the first-order conditions in the new game would contradict this.
Hence $G$ is positive at all other profiles that are close to $\bar x$.

Next, we compare \eqref{eq:agap:L3} with $G$.
By \eqref{eq:agap:log},
\[
    G_i = N_i + 2 \sum_j S_j \big[u_{ij} - \log(1 + u_{ij})\big] .
\]
We subtract $\sum_i a_i^2 G_i$ from the right side of \eqref{eq:agap:L3}.
Since $2 a_i^2 [u_i - \log(1 + u_i)] = z_i^2 + O(|u_i|^3)$ and $\eta_i = p_i / R_i + O(|u_i|)$, the remaining terms on each battlefield, divided by $S$, are
\[
    \sum_i \frac{p_i}{R_i} z_i^2 + Z^2 - Z \sum_i \frac{p_i}{R_i} z_i + O\Big(\sum_i |u_i|^3\Big) .
\]
By the Cauchy--Schwarz inequality, the square of $\sum_i (p_i / R_i) z_i$ is at most $\sum_i p_i / R_i$ times $\sum_i (p_i / R_i) z_i^2$.
Hence the quadratic part is nonnegative if $\sum_i p_i / R_i \le 4$, which holds near $\bar x$.
The formula for $G_i$ shows that $\sum_i |u_i|^3 = O(G^{3/2})$.
Therefore we have
\begin{equation}\label{eq:agap:rate}
    \dot G \le -\amin G + O(G^{3/2})
\end{equation}
in a neighborhood of $\bar x$.

Since $G$ is continuous and vanishes in this neighborhood only at $\bar x$, trajectories that start sufficiently close to $\bar x$ stay in the neighborhood, and $G$ decreases to zero along them.
Thus $\bar x$ is locally attracting.
Along any trajectory that converges to $\bar x$, the bound~\eqref{eq:agap:rate} first shows that $G$ decays exponentially.
Then the error in the resulting bound $\dot G / G \le -\amin + O(\sqrt G)$ is integrable, so $G = O(e^{-\amin t})$.
The velocities are $O(\sqrt G)$, and integrating them gives the bound on the distance to $\bar x$.
The bound on the original Nash gap follows from part~(i).
\end{proof}

\subsection{Convergence in Theorem~\ref{thm:small}}\label{app:thm:small:proof}

We prove the convergence and the rates here and give the examples in \cref{app:blotto:small}.

\begin{proof}
We rescale time such that $\amax = 1$, so the assumption is $\Delta \le \amin^2 / (64 m \Lambda)$.
We use the notation of \cref{app:blotto:log}.

\paragraph{A lower bound on the spending.}
We first show that
\begin{equation}\label{eq:agap:spending}
    S_j > l := \frac{\amin}{14 m \Lambda}
\end{equation}
on every battlefield $j$ at every profile in the limit set.
Fix $j$, and let $L > 0$ be the minimum of $S_j$ over the limit set.
We consider a complete trajectory in the limit set along which $S_j$ attains this minimum at time zero.
If $L$ is small, then battlefield $j$ offers a high marginal utility to every player whose current and optimal expenditures on it are at most $S_j / 2$.
We show that during the preceding unit of time, these players have most of the budget, weighted by the speeds, and that their best responses spend it only on battlefields with little spending.
Then we compare the amount that they would spend on these battlefields with the amount that these battlefields can receive.

For $-1 \le t \le 0$, we have
\begin{equation}\label{eq:agap:L1}
    S_j \le e L , \qquad
    \int_{-1}^0 \sum_i \frac{a_i b_{ij}}{S_j} \dd t \le 1 .
\end{equation}
The first bound holds since $\dot S_j \ge -S_j$.
For the second one, the integral equals the change in $\log S_j$, which is nonpositive, plus the integral of $\sum_i a_i x_{ij} / S_j \le 1$.

At each time, we exclude the players who currently spend more than $S_j / 2$ on battlefield $j$ and those whose best response spends more than $S_j / 2$ on it.
There is at most one player of the first kind at each time.
By \eqref{eq:agap:L1}, the integral over the time interval of the sum of the speeds of the players of the second kind is at most two.
Let $I(t)$ be the set of the remaining players.
Since every speed is at least $\amin$ and the budgets sum to one, $\int_{-1}^0 \sum_i a_i B_i \dd t \ge \amin$.
The excluded players contribute at most $\Delta + 2 \Delta$ to this integral, so
\[
    \int_{-1}^0 \sum_{i \in I(t)} a_i B_i \dd t \ge \amin - 3 \Delta .
\]

For each player $i \in I(t)$, we have $S_j / 2 \le s_{ij} \le S_j$ and $b_{ij} \le S_j / 2$.
The multiplier $\lambda_i = 1 / c_i^2$ is at least her marginal utility on battlefield $j$ at her best response, so
\[
    \lambda_i \ge \frac{v_{ij} s_{ij}}{(s_{ij} + b_{ij})^2}
    \ge \frac{v_{ij} s_{ij}}{(s_{ij} + S_j / 2)^2}
    \ge \frac{4 v_{ij}}{9 S_j} .
\]
The last inequality holds since $s / (s + S_j / 2)^2$ is nonincreasing for $s \ge S_j / 2$.
If her best response spends a positive amount on battlefield $k$, then \eqref{eq:agap:R1} gives $\lambda_i \le v_{ik} / s_{ik}$.
Consequently, all battlefields $k$ on which the best responses of these players spend satisfy
\[
    S_k \le \bar S := \Delta + \frac{9 e}{4} \Lambda L .
\]

For each battlefield $k$, the integral of $\sum_{i \in I(t)} a_i b_{ik}$ over the times in $[-1, 0]$ at which $S_k \le \bar S$ is at most $2 \bar S$.
Indeed, at these times we have
\[
    \sum_{i \in I(t)} a_i b_{ik}
    \le \dot S_k + \sum_i a_i x_{ik} \le \dot S_k + \bar S ,
\]
and the integral of $\dot S_k$ over these times is the change in $\min\{S_k, \bar S\}$, which is at most $\bar S$.
Here we use that $\dot S_k = 0$ at almost every time at which $S_k = \bar S$.
Summing over the battlefields and using $\sum_k b_{ik} = B_i$, we obtain
\[
    \amin - 3 \Delta \le 2 m \bar S = 2 m \Delta + \frac{9 e}{2} m \Lambda L .
\]
Since $(2 m + 3) \Delta / \amin \le 7 / 128$ and $e < 11 / 4$, this implies $L > \amin / (14 m \Lambda)$ and proves \eqref{eq:agap:spending}.

Hence, after some finite time, $S_j \ge l$ on every battlefield, so
\begin{equation}\label{eq:agap:shares}
    \frac{x_{ij}}{S_j} \le \frac{\Delta}{S_j} \le \frac{\Delta}{l} \le \frac{7 \amin}{32} , \qquad
    s_{ij} \ge \frac{25}{32} S_j .
\end{equation}

\paragraph{The Nash gap decreases.}
We consider the trajectory after this time and bound the terms in brackets in \eqref{eq:agap:L3}.
By \eqref{eq:agap:eta} and \eqref{eq:agap:shares}, $\eta_i \le B_i / s_i \le 7 \amin / 25$.
Let $A = \sum_i z_i^2 / R_i$.

Suppose first that $|Z| \le 1$.
Since $R_i \eta_i \le (x_i + b_i) / S$ by \eqref{eq:agap:eta}, we have
\[
    \sum_i R_i \eta_i^2
    \le \frac{7 \amin}{25} \sum_i \frac{x_i + b_i}{S}
    \le \frac{7 \amin}{25} \Big(1 + \frac{2}{\amin}\Big) \le \frac{21}{25} .
\]
Here we used that $\sum_i a_i b_i / S = Z + \sum_i a_i x_i / S \le 2$.
By the Cauchy--Schwarz inequality, $|Z \sum_i \eta_i z_i| \le \sqrt{21 / 25} \, |Z| \sqrt A$.

Suppose now that $|Z| > 1$.
The negative parts of the $z_i$ sum to at most one, so $\sum_i |z_i| \le |Z| + 2 \le 3 |Z|$, and therefore $|Z \sum_i \eta_i z_i| \le (21 / 25) Z^2$.

In both cases, the expression in brackets in \eqref{eq:agap:L3} is at least a positive constant times $A + Z^2$.
Since $G$ is nonnegative, integrating \eqref{eq:agap:L3} and using uniform continuity shows that the velocities tend to zero.
Hence every limit point is a Nash equilibrium.

\paragraph{Uniqueness and rates.}
The bounds in \eqref{eq:agap:shares} hold at every Nash equilibrium, since we can apply \eqref{eq:agap:spending} to the constant trajectory at the equilibrium, which is a regular profile by \cref{lem:blotto:limits}.
On the segment between two Nash equilibria, each winning probability is a ratio of affine functions with a positive denominator, so it lies between its values at the two equilibria and is at most $7 / 32$.
Then $\sum_i p_i / (1 - p_i) \le 32 / 25$ on every battlefield, so \eqref{eq:agap:R2} shows that $F$ is strictly monotone on the segment.
This contradicts the first-order conditions at the two equilibria in the new game unless they coincide.
Therefore the equilibrium is unique, and the trajectory converges to it.
The rates follow from \cref{lem:blotto:log}.
\end{proof}

\subsection{Proof of Theorem~\ref{thm:future:small}}\label{app:thm:future:small:proof}

\begin{proof}
Let $\epsilon = 1 / 500$.
We first show that every profile in the limit set satisfies
\begin{equation}\label{eq:future:price}
    B_i \le \epsilon S_j \qquad\text{for all } i, j ,
\end{equation}
where $S_j$ is the total expenditure on battlefield $j$.
We then compare the best responses with future expenditures.

\paragraph{A lower bound on the spending.}
For $1 \le k \le m$, let $U_k$ be the minimum of $\sum_{j \in J} s_{hj}$ over all profiles in the limit set, all players $h$, and all sets $J$ of $k$ battlefields.
By \cref{lem:blotto:limits}, $U_k > 0$.
Let $W_k = U_k + \Delta$, so $W_m = 1$.
We bound $W_{k + 1}$ from above in terms of $W_k$, and iterating these bounds gives a lower bound on $W_1$.

Fix $k < m$ with $W_k < 1$, and consider a profile, a player $h$, and a set $J$ at which the minimum $U_k$ is attained.
Let $x_i(J)$ and $b_i(J)$ be player $i$'s current and optimal expenditures on $J$, and let $S(J)$ be the total expenditure on $J$.
By the choice of $h$, no player spends more on $J$ than player $h$.
Moreover, $S(J) = U_k + x_h(J) \le W_k$.

We claim that some player $i \ne h$ satisfies $b_i(J) \le x_i(J)$ and has $b_{ij'} > 0$ for some $j' \notin J$.
To see this, consider a complete trajectory in the limit set through the minimizing profile.
At this profile, the derivative of $\sum_{j \in J} s_{hj}$ is zero, i.e., $\sum_{i \ne h} a_i (b_i(J) - x_i(J)) = 0$.
If $b_i(J) < x_i(J)$ for some $i \ne h$, then this player's best response does not spend her whole budget on $J$, and the claim holds.
Otherwise, $b_i(J) = x_i(J)$ for all $i \ne h$, and we choose a player $i \ne h$ who currently spends a positive amount outside $J$.
There is such a player, since $1 - B_h - U_k \ge 1 - W_k > 0$.

We next show that the opponents of player $i$ do not spend much on battlefield $j'$.
Let $I \subseteq J$ be nonempty, let $Q = \sum_{j \in I} s_{ij}$, and let $b_i(I)$ be her optimal expenditure on $I$.
Then
\[
    s_{ij'} \le \Lambda \frac{(Q + b_i(I))^2}{\big(\sum_{j \in I} \sqrt{s_{ij}}\big)^2} ,
    \qquad W_{k + 1} \le W_k + \Delta + s_{ij'} .
\]
For the first inequality, we sum $s_{ij} + b_{ij} \ge c_i \sqrt{v_{ij} s_{ij}}$ over $I$ and use $s_{ij'} < c_i^2 v_{ij'}$.
Both follow from \eqref{eq:agap:R1}, the second one since $b_{ij'} > 0$.
For the second inequality, we add $j'$ to $J$ and use $s_{hj'} \le S_{j'} \le s_{ij'} + \Delta$.

If $I = J$, then $Q \ge S(J) / 2$ since $x_i(J) \le x_h(J)$, and $Q + b_i(J) \le S(J)$.
Since $\big(\sum_{j \in J} \sqrt{s_{ij}}\big)^2 \ge Q$, it follows that $s_{ij'} \le 2 \Lambda W_k$ and hence
\begin{equation}\label{eq:future:step}
    W_{k + 1} \le (2 + 2 \Lambda) W_k .
\end{equation}

If $U_k$ is not too small, we obtain a better bound by choosing the battlefields in $J$ on which player $i$'s opponents spend the least.
We can assume that $\Delta \le 1 / 2$.
Let $r$ be the smallest index with $U_r \ge \Delta$, which exists since $U_m = 1 - \Delta$.
For $k \ge r$, let $I$ consist of the $r$ battlefields in $J$ with the smallest $s_{ij}$.
Then $Q \ge U_r \ge \Delta$, and the maximum $\sigma$ of $s_{ij}$ over $I$ satisfies $\sigma \le W_k / (k - r + 1)$.
Since $\sqrt{s_{ij}} \ge s_{ij} / \sqrt\sigma$ on $I$ and $\sigma \le Q$, we obtain
\[
    s_{ij'} \le \Lambda \sigma \Big(1 + \frac\Delta Q\Big)^2 \le \Lambda (\sigma + 3 \Delta) , \qquad
    W_{k + 1} \le \Big(1 + \frac{\Lambda}{k - r + 1}\Big) W_k + (1 + 3 \Lambda) \Delta .
\]
Both this bound and \eqref{eq:future:step} are trivial if $W_k = 1$.

To iterate the last bound, let $P_1 = 1$, $P_{k + 1} = (1 + \Lambda / k) P_k$, and $D = 1 + (1 + 3 \Lambda) \sum_{j \ge 2} 1 / P_j$.
Taking logarithms, we see that $P_k$ is of order $k^\Lambda$, so $D$ is finite because $\Lambda > 1$.
We can therefore choose $c_\Lambda$ so small that $(501 + D + 4 (1 + \Lambda)) P_m \Delta < 1$.

If $r > 1$, then $W_{r - 1} < 2 \Delta$, so \eqref{eq:future:step} gives $W_r \le 4 (1 + \Lambda) \Delta$.
Dividing the bounds for $k = r, \ldots, m - 1$ by the numbers $P_{k - r + 2}$ and adding them, we obtain $1 = W_m \le P_m (4 (1 + \Lambda) + D) \Delta$, which contradicts the choice of $c_\Lambda$.
Hence $r = 1$, and the same iteration gives $1 \le P_m (U_1 + D \Delta)$.
Therefore $U_1 \ge 500 \Delta$, which proves \eqref{eq:future:price}.

\paragraph{Averaging the comparison with future expenditures.}
By \cref{app:blotto:log}, the best responses are Lipschitz continuous on the limit set, so there is a stationary distribution on it (\cref{app:future:identity}).
As marginal costs we use the negative logarithms of the marginal utilities.
We consider one battlefield $j$ and omit its index except for the values.
With $\tau_i = 1 / a_i$, player $i$'s marginal cost at her best response is
\[
    m_i = 2 \log(S + \tau_i \dot x_i) - \log(S - x_i) - \log v_{ij} .
\]
The constant $\log v_{ij}$ does not contribute to \eqref{eq:future:stationary}, since $\E[\mathcal D x_i] = 0$ by stationarity.

We apply \cref{lem:future:identity} with $\delta = 1 / 2$ and $\alpha = 3 / 2$.
Let $u_i$, $v_i$, $z_i$, and $R_i$ be the functions in the lemma for player $i$, and let $U = \sum_i u_i$.
For the function $A$ in the lemma, we take
\[
    A_i = \log U - \log(1 - s_i) + 2 \log(1 + e_i) , \qquad
    s_i = \frac{u_i}{U} , \qquad e_i = \frac{\delta \tau_i v_i}{U} .
\]
At $y = 0$, this is $m_i + \log v_{ij}$.
By \cref{lem:future:feasible}, both $u_i$ and $u_i + \delta \tau_i v_i$ lie in $[0, B_i]$, so \eqref{eq:future:price} gives
\[
    0 \le s_i \le \epsilon , \qquad |e_i| \le \epsilon .
\]
Because of these bounds, the last two logarithms in $A_i$ have only a small effect.

We use the normalized derivatives
\[
    V_i = \frac{y v_i}{U} , \qquad Z_i = \frac{y z_i}{U} , \qquad r_i = \frac{y R_i}{v_i} , \qquad
    W = \sum_i V_i , \qquad Q = \sum_i Z_i , \qquad \eta_i = \frac{\tau_i V_i^2}{y} = 2 e_i V_i ,
\]
where products that contain $r_i$ are defined by continuity if $v_i = 0$.
Let $\langle f \rangle$ be the expectation of $\int_0^\infty f \, U y^{-5/2} \dd y$ over the stationary process, and let $\|f\| = \langle f^2 \rangle^{1/2}$.
We will compare the three quantities
\[
    I_W = \langle W^2 \rangle , \qquad
    I_V = \Big\langle \sum_i V_i^2 \Big\rangle , \qquad
    I_R = \Big\langle \sum_i \eta_i r_i^2 \Big\rangle ,
\]
which are finite by the estimates in the proof of \cref{lem:future:identity}.

They arise from the three terms in $A_i$ as follows.
We apply \eqref{eq:future:pair} to $A_i$ and sum over the players.
Up to the factor $\alpha / \Gamma(\alpha)$, this expresses the contribution of the battlefield to \eqref{eq:future:stationary} as the sum of
\begin{equation}\label{eq:future:shares}
    I_W + \Big\langle \sum_i \frac{V_i^2 - s_i V_i W - 2 s_i (V_i Q - Z_i W)}{1 - s_i} \Big\rangle
\end{equation}
for the terms $\log U - \log(1 - s_i)$ and
\begin{equation}\label{eq:future:replies}
    2 \Big\langle \sum_i \eta_i \Big[\frac{r_i^2 - r_i W}{1 + e_i} - \psi(e_i) Q\Big] \Big\rangle ,
    \qquad \psi(e) = \frac{e - \log(1 + e)}{e^2} ,
\end{equation}
for the terms $2 \log(1 + e_i)$, where $\psi(0) = 1 / 2$.
For \eqref{eq:future:shares}, we use $z_i = \delta v_i - y R_i$.
For \eqref{eq:future:replies}, we use $y \, \partial_y e_i = e_i (r_i - W)$ and integrate $U \partial_t (e_i - \log(1 + e_i))$ by parts in time.

The squares in \eqref{eq:future:shares} and \eqref{eq:future:replies} give at least $I_W + I_V + 2 I_R / (1 + \epsilon)$.
In the following, we bound the other terms, in particular those that contain the time derivatives $Q$ and $Z_i$.

\paragraph{Changes in the total.}
Consider the probability density of $h$ that is proportional to $S(t + h) K(y, h)$, let $\omega = y / h$, and write $\E_*$ for the expectation under this density.
As for \eqref{eq:future:domain}, we obtain
\[
    W = \tfrac32 - \E_*[\omega] , \qquad
    Q = \E_*\big[\tfrac52 \omega - \omega^2\big] \le \big(\tfrac32 - W\big) (1 + W) .
\]
In particular, $W \le 3 / 2$ and $Q \le 25 / 16$.

We first bound $W^2$ and $Q$ in terms of $I_W$.
By \eqref{eq:future:pde}, $y W_y = (\frac32 - W) W - Q$.
Integrating the derivative of $U y^{-3/2} W^3$ in $y$ therefore gives $\langle Q W^2 \rangle = \frac23 \langle (\frac32 - W) W^3 \rangle$.
With the upper bound on $Q$, it follows that
\[
    \langle W^4 \rangle \le \tfrac92 I_W - \tfrac32 \langle W^3 \rangle
    \le \tfrac92 I_W + \tfrac32 \sqrt{I_W \langle W^4 \rangle} ,
    \qquad\text{so}\quad \|W^2\| \le 3 \sqrt{I_W} .
\]
For each player we have
\[
    \langle Z_i^2 \rangle = \big\langle (1 - W) Z_i V_i + \tfrac12 Q V_i^2 \big\rangle .
\]
To see this, we substitute $z_i = \delta v_i - y R_i$ in one factor of $z_i^2 / U$, integrate by parts in $y$, and use $\E[v_i \partial_t v_i / U] = \E[v_i^2 U_t / (2 U^2)]$.
The same identity holds for the total and gives $\langle Q^2 \rangle = \langle Q W (1 - W / 2) \rangle$, so $\|Q\| \le \frac52 \sqrt{I_W}$.

We now bound the terms $Z_i$ of the individual players.
Applying the Cauchy--Schwarz inequality to the kernel and using $s_i \le \epsilon$, we obtain
\[
    \sum_i V_i^2 \le \epsilon \, \E_*\big[(\tfrac32 - \omega)^2\big]
    = \epsilon \big(\tfrac32 + \tfrac12 W - Q\big) , \qquad
    \Big\langle W^2 \sum_i V_i^2 \Big\rangle \le 11 \epsilon I_W .
\]
The second bound uses $W \le 3 / 2$ and the bounds on $\|W^2\|$ and $\|Q\|$.
Let $H = \langle \sum_i Z_i^2 \rangle^{1/2}$.
Summing the identities for $\langle Z_i^2 \rangle$ over the players gives
\[
    H^2 \le H \big(\sqrt{I_V} + \sqrt{11 \epsilon I_W}\big) + I_V ,
    \qquad\text{so}\quad H \le 2 \sqrt{I_V} + \sqrt{11 \epsilon I_W} .
\]

\paragraph{Changes in the individual expenditures.}
Next, we bound the sum $J$ of the numbers $\eta_i \ge 0$.
Let $J_+$ be the sum over the players with $v_i > 0$, and let $J_- = J - J_+$.
As above, $V_i \le \frac32 s_i$, and thus $\sum_i |V_i| \le 3 - W$.
Since $\eta_i = 2 e_i V_i$ and $|e_i| \le \epsilon$,
\[
    J \le 2 \epsilon (3 - W) , \qquad \langle W^2 J \rangle \le 12 \epsilon I_W .
\]
If $v_i \le 0$, then $|e_i| \le s_i$, since $u_i + \delta \tau_i v_i \ge 0$.
Hence $\|J_-\| \le 2 \sqrt{\epsilon I_V}$ by the Cauchy--Schwarz inequality.

To bound $J_+$, we use a weighted sum of the same numbers in which no denominator is close to zero.
For $\zeta > 0$ and all players with $v_i > 0$, let $w_i = y v_i / (u_i + \zeta)$, and let
\[
    I_\zeta = \Big\langle \sum_{i \colon v_i > 0} \eta_i w_i \Big\rangle .
\]
Then $0 < w_i \le 3 / 2$, and $I_\zeta$ is finite by the estimates in the proof of \cref{lem:future:identity}.
Let $S_{\min} > 0$ be the minimum of $S$ over the limit set.
As an average of future values of $S$, the number $U$ is at least $S_{\min}$.
Hence the numbers $(u_i + \zeta) / U$ sum to at most $1 + n \zeta / S_{\min}$, and by the Cauchy--Schwarz inequality,
\[
    J_+^2 \le \Big(1 + \frac{n \zeta}{S_{\min}}\Big) \sum_{i \colon v_i > 0} \frac{\eta_i^2 U}{u_i + \zeta}
    = 2 \Big(1 + \frac{n \zeta}{S_{\min}}\Big) \sum_{i \colon v_i > 0} \eta_i e_i w_i .
\]
Since $|e_i| \le \epsilon$, this gives
\begin{equation}\label{eq:future:plus}
    \|J_+\| \le \sqrt{2 \epsilon \Big(1 + \frac{n \zeta}{S_{\min}}\Big) I_\zeta} .
\end{equation}

We bound $I_\zeta$ as in the proof of \eqref{eq:future:cube}.
Integrating the derivative of $y^{1/2} \tau_i (v_i)_+^3 / ((u_i + \zeta) U)$ in $y$, and using that the expected time derivative of $\tau_i y (v_i)_+^3 / ((u_i + \zeta) U)$ is zero, we obtain
\begin{align*}
    0 &= \Big\langle \sum_{i \colon v_i > 0} \eta_i w_i \big(\tfrac12 + 3 r_i - w_i - W\big) \Big\rangle , \\
    0 &= \Big\langle \sum_{i \colon v_i > 0} \eta_i w_i \big(-Q - \tfrac12 w_i + (3 - 2 w_i - 3 W) r_i + 6 r_i^2\big) \Big\rangle .
\end{align*}
Subtracting the second identity from one half of the first one, we see that for all sufficiently small $\zeta$,
\begin{align*}
    \tfrac14 I_\zeta &= \Big\langle \sum_{i \colon v_i > 0} \eta_i w_i
    \big(-Q + \tfrac12 W + (\tfrac32 - 2 w_i) r_i + 6 r_i^2 - 3 r_i W\big) \Big\rangle \\
    &\le 7 \sqrt{\epsilon I_W I_\zeta} + 2 \sqrt{I_R I_\zeta} + 9 I_R + 16 \sqrt{\epsilon I_W I_R} .
\end{align*}
The four bounds follow from $w_i \le 3 / 2$ and the Cauchy--Schwarz inequality.
For the first one, we also use the bound on $\|Q\|$ and \eqref{eq:future:plus}, which give the factor $\frac32 (\frac52 + \frac12) \sqrt2 < 7$ in the limit $\zeta \to 0$, and for the last one, we use the bound on $\langle W^2 J \rangle$.
Solving for $\sqrt{I_\zeta}$, we obtain $\sqrt{I_\zeta} \le 12 \sqrt{I_R} + 28 \sqrt{\epsilon I_W}$.
We insert this in \eqref{eq:future:plus} and let $\zeta$ tend to zero.
Together with the bound on $\|J_-\|$, this gives
\[
    \|J\| \le \sqrt{2 \epsilon} \, \big(12 \sqrt{I_R} + 28 \sqrt{\epsilon I_W}\big) + 2 \sqrt{\epsilon I_V} .
\]

\paragraph{Combining the estimates.}
Since $\sum_i s_i^2 \le \epsilon$, the Cauchy--Schwarz inequality and the bounds on $\|Q\|$ and $H$ show that \eqref{eq:future:shares} is at least
\[
    I_W + I_V - \frac{\sqrt\epsilon}{1 - \epsilon} \Big(10 \sqrt{I_W I_V} + 2 \sqrt{11 \epsilon} \, I_W\Big)
    \ge I_W + I_V - 11 \sqrt{\epsilon I_W I_V} - 7 \epsilon I_W .
\]
Since $0 < 2 \psi(e_i) \le 1 / (1 - \epsilon)$, the expression \eqref{eq:future:replies} is at least
\[
    \frac{2 I_R}{1 + \epsilon} - \frac{2 \sqrt{12 \epsilon I_W I_R} + \|Q\| \|J\|}{1 - \epsilon}
    \ge 1.99 I_R - 50 \sqrt{\epsilon I_W I_R} - 100 \epsilon I_W - 6 \sqrt{\epsilon I_W I_V} .
\]
The sum of the two lower bounds is positive unless $I_W = I_V = I_R = 0$, since
\[
    107 + \frac{17^2}{4} + \frac{50^2}{4 \cdot 1.99} < 500 = \frac1\epsilon .
\]

Thus the contribution of every battlefield to \eqref{eq:future:stationary} is nonnegative, and since their sum is at most zero, $I_V = 0$ on every battlefield.
As in \cref{app:thm:future:power:proof}, all velocities are then zero almost surely.
Hence every stationary distribution is supported on Nash equilibria, and the limit set contains an equilibrium.

\paragraph{Convergence.}
The bound~\eqref{eq:future:price} also holds at every Nash equilibrium, since we can apply it to the constant trajectory at the equilibrium.
Thus all winning probabilities at an equilibrium are at most $\epsilon$, and so are those on the segment between two equilibria.
By \eqref{eq:agap:R2}, the equilibrium is therefore unique, as in \cref{app:thm:small:proof}.
Since $\sum_i q_{ij} / (1 - q_{ij}) \le 1 / (1 - \epsilon) < 4$ for the winning probabilities $q_{ij}$ at this equilibrium, \cref{lem:blotto:log} shows that it is locally attracting.
It is a limit point of the trajectory, so the trajectory converges to it, and the lemma gives the rates.
\end{proof}

\subsection{Proof of Theorem~\ref{thm:shares}}\label{app:shares}

At an equilibrium, player $i$ wins battlefield $j$ with probability $1 - \lambda_i S_j / v_{ij}$ if she spends on it, where $\lambda_i$ is her Lagrange multiplier and $S_j$ is the total expenditure.
Thus the players on a battlefield are related only through $S_j$, and the expenditures of one player on different battlefields only through $\lambda_i$.
In both parts of the proof, we therefore compare the changes in these two quantities.
To prove uniqueness, we consider the changes between two equilibria.
To prove local attraction, we suppose that the linearized dynamics have an eigenvalue on the imaginary axis and consider the corresponding changes, which are complex numbers.

In \cref{app:shares:tests} we state the two conditions that define $c_{\rm dyn}$ and $c_{\rm stat}$.
We show that they imply local attraction in \cref{app:shares:attraction} and uniqueness in \cref{app:shares:uniqueness}.
In \cref{app:shares:sharp} we construct games showing that both constants are sharp, and in \cref{app:shares:numbers} we verify the decimal bounds on them.

\subsubsection{The Two Conditions}\label{app:shares:tests}

To motivate the conditions, suppose that the linearized dynamics have the eigenvalue $\ii \omega$, and consider the corresponding changes on one battlefield.
Let $U$ be the change in $\log S$, and let $-m_i$ be the change in $\log \lambda_i$.
Here we suppose that $U \ne 0$.
We will see in \eqref{eq:shares:M6} that if player $i$ wins this battlefield with probability $q > 0$ at the equilibrium, then the ratio between the change in her expenditure and the change in $S$ is
\[
    \frac{(1 - q) u - (1 - 2 q)}{1 + \ii \nu} , \qquad\text{where}\quad
    u = \frac{m_i}{U} \quad\text{and}\quad \nu = \frac{2 (1 - q) \omega}{a_i} .
\]
On each battlefield, these ratios sum to one.
Moreover, since her budget is fixed, the changes in a player's expenditures sum to zero over the battlefields.
This remains true if we multiply them by any function of $m_i$, which does not depend on the battlefield.

We combine the two facts by using functions of the form $P(u) = |u|^{p - 1} u$ with $P(0) = 0$ for an exponent $p > 0$.
They satisfy $P(u U) = P(u) P(U)$, so we can add the inequalities for battlefields with different values of $U$.

\paragraph{Local attraction.}
We consider an exponent $p > 0$ and a real number $k$ that satisfy
\begin{equation}\label{eq:shares:M1}
    k_0 := \frac{|1 - p|}{2 \sqrt p} \le k , \qquad k k_0 \le 1 .
\end{equation}
For $0 \le q < 1$, let
\begin{equation}\label{eq:shares:M2}
    g(q) = \sup_{u \in \mathbb C , \, \nu \ge 0}
    \Re \frac{(1 + \ii k) \big(1 - \overline{P(u)}\big) \big((1 - q) u - (1 - 2 q)\big)}{1 + \ii \nu} .
\end{equation}
Let $c_{\rm dyn}$ be the largest $c \in [1 / 2, 1)$ such that some $p$ and $k$ satisfy \eqref{eq:shares:M1} and
\begin{equation}\label{eq:shares:M3}
    g(c) + g(1 - c) \le 1 .
\end{equation}

\paragraph{Uniqueness.}
Here all changes are real and there is no eigenvalue.
We therefore consider any $p > 0$ and take the supremum in \eqref{eq:shares:M2} only over real $u$, with $k = \nu = 0$.
Let $c_{\rm stat}$ be the largest $c \in [1 / 2, 1)$ for which \eqref{eq:shares:M3} holds for some $p > 0$ with this definition of $g$.

We refer to the two definitions of $g$ as the complex case and the real case.
We now show that only two players per battlefield matter and that both maxima exist.

\paragraph{Properties of $g$.}
We first show that for all complex numbers $u$ and $v$,
\begin{equation}\label{eq:shares:angle}
    \big|\Im \big[(\overline{P(u)} - \overline{P(v)}) (u - v)\big]\big|
    \le k_0 \, \Re \big[(\overline{P(u)} - \overline{P(v)}) (u - v)\big] .
\end{equation}
At a nonzero point $u$, the derivative of $P$ multiplies changes in the radial direction by $p |u|^{p - 1}$ and changes in the tangential direction by $|u|^{p - 1}$.
For a change with the components $x$ and $y$ in these directions, \eqref{eq:shares:angle} therefore reduces to $|1 - p| |x y| \le k_0 (p x^2 + y^2)$, which holds by the definition of $k_0$.
Integrating along the segment from $v$ to $u$ gives \eqref{eq:shares:angle}, also if the segment passes through zero, where the derivative of $P$ is integrable.
If $p \ne 1$ and $u \ne v$, the inequality is strict, since equality would require a fixed nonzero ratio $y / x$ along the whole segment.
By considering short segments, we see that $k_0$ is the best constant.

For $q = 0$, let $A + \ii B = (\overline{P(u)} - 1) (u - 1)$.
Then the expression in \eqref{eq:shares:M2} is $-[(1 + k \nu) A - (k - \nu) B] / (1 + \nu^2)$.
By \eqref{eq:shares:M1} and \eqref{eq:shares:angle} with $v = 1$, it is negative for all $u \ne 1$.
In the real case, this holds since $P$ is strictly increasing.
Hence $g(0) = 0$, and the supremum is attained only at $u = 1$.
As a supremum of affine functions, $g$ is convex.
For $q > 0$, it is positive, as we see by choosing a real $u$ slightly below one and $\nu = 0$.
Therefore $g$ is strictly increasing.

For $q > 0$, the supremum is attained.
Indeed, if $k > 0$, then for large $|u|$ the term $-(1 - q) |u|^{p + 1} (1 + k \nu) / (1 + \nu^2)$ dominates the lower powers of $|u|$ uniformly in $\nu$, since $(1 + \nu) / (1 + k \nu)$ is bounded.
For bounded $u$, the expression tends to zero uniformly as $\nu$ tends to infinity.
In the real case, the leading term is also negative.
The remaining case is $k = 0$ and $p = 1$, in which we compute $g$ explicitly below.

It follows that $g$ is not affine on any interval $[0, r]$ with $r > 0$.
Otherwise, the affine function for a maximizer at an interior point of the interval would agree with $g$ on the whole interval.
At $q = 0$, this requires $u = 1$, but for $u = 1$ the affine function is zero.
Since $g$ is convex and $g(0) = 0$, we obtain $g(x) + g(y) < g(x + y)$ for $x, y > 0$ with $x + y < 1$.

Consider now numbers $q_i \in [0, c]$ with $\sum_i q_i \le 1$, where $c \ge 1 / 2$.
Then
\begin{equation}\label{eq:shares:M4}
    \sum_i g(q_i) \le g(c) + g(1 - c) .
\end{equation}
Indeed, by convexity, the sum does not decrease if we transfer mass from a smaller $q_i$ to a larger one until the smaller one is zero or the larger one is $c$.
Once one of them is $c$, we can combine all the others into one.
The inequality is strict if more than two of the $q_i$ are positive or if their sum is less than one.

\paragraph{The maxima exist.}
Suppose first that $p = 1$ and $k = 0$.
With $z = ((1 - q) u - (1 - 2 q)) / (1 + \ii \nu)$, the expression in \eqref{eq:shares:M2} is $(q \Re z - |z|^2) / (1 - q)$.
Hence
\begin{equation}\label{eq:shares:quadratic}
    g(q) = \frac{q^2}{4 (1 - q)} ,
\end{equation}
and \eqref{eq:shares:M3} holds for all $c$ up to $(1 + \sqrt{3 / 7}) / 2 > 0.82$, in both cases.
For $c = 5 / 6$, \eqref{eq:shares:M3} fails for all parameters, since $u = -1$ and $\nu = 0$ give $g(c) \ge 6 c - 4 = 1$ and since $g(1 - c) > 0$.
Since $g$ is convex, $g(c) + g(1 - c)$ is nondecreasing in $c \in [1 / 2, 1)$, so \eqref{eq:shares:M3} also fails for all larger $c$.

It remains to show that we can restrict the parameters to a compact set.
In the complex case, \eqref{eq:shares:M1} implies $k_0 \le 1$ and hence $3 - 2 \sqrt2 \le p \le 3 + 2 \sqrt2$.
If \eqref{eq:shares:M3} holds, then $g(1 / 2) \le 1 / 2$.
Since $u = -\ii$ and $\nu = 0$ give $g(1 / 2) \ge (k - 1) / 2$, it follows that $k \le 2$.
In the real case, consider $c \ge 0.82$.
As $p$ tends to zero, a fixed negative $u$ close to zero gives a lower bound on $g(c)$ close to $2 (2 c - 1) > 1$.
Thus \eqref{eq:shares:M3} fails for all sufficiently small $p$, and $u = -3 / 2$ shows that it fails for all sufficiently large $p$.
Finally, $g$ is a supremum of continuous functions of $q$ and the parameters, so \eqref{eq:shares:M3} defines a closed set, and both maxima exist.

\subsubsection{Local Attraction}\label{app:shares:attraction}

Let $p$ and $k$ be parameters for which \eqref{eq:shares:M3} holds with $c = c_{\rm dyn}$.
Consider a strictly complementary equilibrium with $q_{ij} \le c_{\rm dyn}$ for all $i$ and $j$.
We first restrict each player to the battlefields on which she spends at this equilibrium.

Let $S_j$ be the total expenditure on battlefield $j$ at the equilibrium.
We write a change in the expenditures as $S_j d_{ij}$, where $d_{ij} = 0$ if $q_{ij} = 0$, and let $U_j = \sum_i d_{ij}$.
Let $-m_i$ be the resulting change in the logarithm of player $i$'s Lagrange multiplier at her best response.
By \eqref{eq:agap:R1}, the logarithm of $t_{ij}$ changes by
\[
    \frac12 \left(m_i + \frac{U_j - d_{ij}}{1 - q_{ij}}\right)
\]
on the battlefields on which she spends, and at the equilibrium $t_{ij} = S_j$.
Hence the linearized dynamics have the eigenvalue $\ii \omega$ if and only if there is a nonzero solution of
\begin{equation}\label{eq:shares:M6}
    d_{ij} = \frac{(1 - q_{ij}) m_i - (1 - 2 q_{ij}) U_j}{1 + \ii (1 - q_{ij}) \tau_i} , \qquad
    \sum_j S_j d_{ij} = 0 , \qquad \tau_i = \frac{2 \omega}{a_i} ,
\end{equation}
where the first equation applies if $q_{ij} > 0$.
The second equation expresses the budget constraint and determines $m_i$.
By complex conjugation, it suffices to consider $\omega \ge 0$.

\paragraph{There is no imaginary eigenvalue.}
Suppose that \eqref{eq:shares:M6} has a nonzero solution.
Consider a battlefield, and omit its index.
If $U \ne 0$, then $u_i = m_i / U$ and $\nu_i = (1 - q_i) \tau_i$ are the variables in \eqref{eq:shares:M2}.
Since $\sum_i d_i / U = 1$ and $\overline{P(m_i)} d_i = |U|^{p + 1} \, \overline{P(u_i)} d_i / U$, we obtain
\[
    \sum_i \Re \big[(1 + \ii k) \overline{P(m_i)} d_i\big]
    \ge |U|^{p + 1} \Big(1 - \sum_i g(q_i)\Big) \ge 0 ,
\]
where the last step uses \eqref{eq:shares:M4}.
If $U = 0$ and some $d_i$ is not zero, then the left side is positive by \eqref{eq:shares:M6}.
We multiply this inequality by $S_j$ and sum over the battlefields.
By the budget constraints, the left side is then zero, so all inequalities hold with equality.
By \eqref{eq:shares:M4}, on every battlefield with some $d_{ij} \ne 0$ exactly two players spend at the equilibrium.

To exclude this, we multiply the first equation in \eqref{eq:shares:M6} by $(1 + \ii (1 - q_{ij}) \tau_i) \, \overline{d_{ij}} / (1 - q_{ij})$, take real parts, multiply by $S_j$, and sum over all $i$ and $j$.
The terms with $m_i$ sum to zero by the budget constraints.
The other terms on battlefield $j$ are $2 S_j$ times the form in \eqref{eq:agap:R2}, applied to the real and to the imaginary parts of the $d_{ij}$.
Suppose that the two players on a battlefield win it with probabilities $r$ and $1 - r$.
Then the minimum of the form in \eqref{eq:agap:R2} for $\Xi = 1$ is
\[
    \frac18 \left(6 - \frac{r}{1 - r} - \frac{1 - r}{r}\right) ,
\]
which is positive for $1 / 6 \le r \le 5 / 6$.
For $\Xi = 0$, the form is positive unless all $\xi_i$ are zero.
Since $c_{\rm dyn} < 5 / 6$, it follows that all $d_{ij}$ are zero, which is a contradiction.
Hence there is no eigenvalue on the imaginary axis.

\paragraph{All eigenvalues have negative real parts.}
We replace every $q_{ij}$ in the linearization by $\theta q_{ij}$ with $0 \le \theta \le 1$, and we keep the numbers $S_j$, the speeds, and the battlefields on which each player spends.
This gives a continuous family of matrices, since the $m_i$ are still determined by the budget constraints.
For $\theta = 0$, the form in \eqref{eq:agap:R2} is positive definite.
If we repeat the last calculation for an arbitrary eigenvalue $\lambda$, we obtain the additional terms $2 \Re(\lambda) S_j |d_{ij}|^2 / a_i$.
Hence $\Re \lambda < 0$ for $\theta = 0$.
The argument above excludes imaginary eigenvalues for every $\theta$, since it only requires that the winning probabilities on a battlefield sum to at most one.
By continuity, all eigenvalues have negative real parts for $\theta = 1$.

It remains to include the battlefields on which a player does not spend at the equilibrium.
By strict complementarity, her best response on them is zero near the equilibrium, so the linearization has a triangular structure with the additional eigenvalues $-a_i$.
By \eqref{eq:agap:R1}, the best responses are smooth near the equilibrium, which is therefore locally exponentially attracting.

\paragraph{Equilibria that are not strictly complementary.}
Suppose now that $q_{ij} \le (1 + \sqrt{3 / 7}) / 2$ for all $i$ and $j$.
On each battlefield, \eqref{eq:shares:M4} for the function in \eqref{eq:shares:quadratic} and $\sum_i q_i = 1$ give
\[
    K := \sum_i \frac{q_i}{1 - q_i} = 1 + \sum_i \frac{q_i^2}{1 - q_i} \le 5 .
\]
We now consider all $n$ players, including those with $q_i = 0$.
The minimum of the form in \eqref{eq:agap:R2} for $\Xi = 1$ is attained at $\xi_i = 1 / 2 - (n - 2) (1 - q_i) / (2 (n - 1))$, and it equals
\[
    \frac18 \left(8 - n - K + \frac{(n - 2)^2}{n - 1}\right)
    = \frac18 \left(5 - K + \frac{1}{n - 1}\right) > 0 .
\]
Thus the game with the utilities in \eqref{eq:agap:log} is strongly monotone in a neighborhood of the equilibrium.
It has the same best responses as the original game, and they are continuous near the equilibrium.
We restrict each player's action set to the actions in a small closed ball around her equilibrium action, such that the game is strongly monotone on the restricted sets.
By the local argument in the proof of \cref{thm:rosen}, trajectories of the restricted game that start sufficiently close to the equilibrium stay as close to it as we like, and their distance to it decays exponentially.
Close to the equilibrium, the best responses of the original game belong to the restricted sets by continuity, so they are also the best responses of the restricted game.
Hence these trajectories are also the trajectories of the original game.

\subsubsection{Uniqueness}\label{app:shares:uniqueness}

Suppose that $q_{ij} \le c_{\rm stat}$ for all $i$ and $j$ at one equilibrium.
We show that there is no other equilibrium.
In contrast to local attraction, we now have to consider large changes in the totals and the multipliers, and we know the bound on the winning probabilities at only one of the two equilibria.
We therefore apply the same nonlinear transformation to the totals and to the multipliers, and we choose it such that the critical case is the one in which the total on a battlefield changes very little.

\paragraph{The constant $c_{\rm stat}$.}
For $r, t > 0$, let
\[
    H(p, c, r, t) = (1 + r^p) \big(2 c - 1 - (1 - c) r\big) + (1 - t^p) (1 - 2 c + c t) .
\]
The first term is the expression in \eqref{eq:shares:M2} for $q = c$ and $u = -r$ in the real case, and the second one is the expression for $q = 1 - c$ and $u = t$.
We consider the solution of
\begin{equation}\label{eq:shares:O1}
    H = 1 , \qquad H_p = H_r = H_t = 0
\end{equation}
that agrees up to $10^{-11}$ in each coordinate with
\[
    (p, c, r, t) \approx (0.663146188974896, \, 0.832376219553388, \, 0.983375381354385, \, 0.898388019955123) .
\]
The existence of this solution is one of several finite calculations in this proof, which we describe at the end of the subsection.
From now on, $p$, $c$, $r$, and $t$ denote this solution.

We first show that $c_{\rm stat} \le c$.
Since $H$ is strictly increasing in $c$, it suffices to find, for every exponent $p' > 0$, a number $r' > 0$ with $H(p', c, r', t) \ge 1$.
For $p' \in [0.63, 0.70]$, we choose $r' = r + 3 (p' - p) / 2$.
Then $H(p', c, r', t)$ is equal to one at $p' = p$, and by \eqref{eq:shares:O1} its derivative in $p'$ vanishes there.
Since its second derivative is positive on the interval, it is at least one.
For the other $p' < 1$, one of the choices $r' \in \{1, 0.94, 0.91\}$ gives a number larger than one.
For $p' \ge 1$, we choose $r' = 1$, for which $H$ is increasing in $p'$ and larger than one at $p' = 1$.

It remains to show that \eqref{eq:shares:M3} holds for this $p$ and $c$, so that $c_{\rm stat} = c$, and that there is no second equilibrium.
We prove both with the same inequality.

\paragraph{Ratios of totals and multipliers.}
Suppose that there is another equilibrium.
We use the superscript $0$ for the given equilibrium and the superscript $1$ for the other one.
For player $i$'s Lagrange multipliers $\lambda_i^0$ and $\lambda_i^1$, let $\rho_i = \lambda_i^1 / \lambda_i^0$.
On a battlefield with the totals $S^0$ and $S^1$, let $w = S^0 / S^1$, and let $v_i$ be player $i$'s value.
By \eqref{eq:agap:R1}, she wins this battlefield with probability $[1 - \lambda_i^0 S^0 / v_i]_+$ at the first equilibrium and $[1 - \lambda_i^1 S^1 / v_i]_+$ at the second one.
Thus her winning probability does not decrease if $\rho_i \le w$, and it does not increase if $\rho_i \ge w$.

We first show that $0 < w < 2$ on every battlefield.
If $w$ were larger than one and larger than every $\rho_i$, then all positive winning probabilities would increase, which is impossible since they sum to one.
Hence $w \le \max\{1, \rho\}$, where $\rho = \max_i \rho_i$.
Suppose that $\rho > 1$, and consider a player with $\rho_i = \rho$.
Since $w \le \rho$ on every battlefield, she does not start to spend on any new battlefield.
By her budget constraint, there is a battlefield on which she spends a positive amount at the first equilibrium and at least the same amount at the second one.
On this battlefield $w < 1$, since otherwise the total and her winning probability would not increase and one of them would decrease.
Let $q > 0$ be her winning probability at the first equilibrium, and let $s = 1 - q$ and $y = 1 / w > 1$.
Since her expenditure does not decrease, $y (1 - s \rho y) \ge q$.
At $y = 1$, the left side is less than $q$, so its derivative there is positive, which implies $s < 1 / 2$ and $q > 1 / 2$.
Its maximum over $y$ is $1 / (4 s \rho)$, and therefore
\[
    \rho \le \frac{1}{4 q s} \le \frac{1}{4 c (1 - c)} < 2 .
\]

\paragraph{Transforming the changes.}
For a constant $0 < \gamma < 1$ that we choose below, let $Q(y) = (1 - \gamma) y^3 + \gamma y^4$ and
\[
    m_i = 1 - Q(\rho_i) , \qquad U = 1 - Q(w) .
\]
Let $\Delta x_i = x_i^1 - x_i^0$ be the change in player $i$'s expenditure on the battlefield.
We show that
\begin{equation}\label{eq:shares:sum}
    \sum_i P(m_i) \Delta x_i > 0
\end{equation}
on every battlefield on which some expenditure changes.
Since $P(m_i)$ does not depend on the battlefield, the sum of \eqref{eq:shares:sum} over the battlefields contradicts the budget constraints.
Hence no expenditure changes, and the two equilibria are the same.

If $w = 1$, then the total does not change, and every term in \eqref{eq:shares:sum} is nonnegative and positive if $\Delta x_i \ne 0$.
We now suppose that $w \ne 1$, and let $u_i = m_i / U$.

If $u_i \ge 1$, then $(P(m_i) - P(U)) \Delta x_i \ge 0$.
To see this, suppose first that $w < 1$.
Then $U > 0$ and $\rho_i \le w$, so neither the total nor the player's winning probability decreases.
If $w > 1$, both factors have the opposite signs.

If $u_i < 1$, we omit the index $i$ and let
\[
    q = \frac{x^0}{S^0} , \qquad s = 1 - q , \qquad
    d = \frac{\rho / w - 1}{1 - w} > 0 , \qquad
    l = 1 + (1 - w) d = \frac\rho w .
\]
If the player spends a positive amount at both equilibria, then her winning probability at the second one is $1 - s l$, and
\[
    \frac{\Delta x}{S^1 - S^0} = q - s d .
\]
If she spends nothing at one of them, then this ratio is at most zero.
Indeed, her winning probability does not increase if $w < 1$, and it does not decrease if $w > 1$.

Let $F = 1 - u$.
By the definitions of $m_i$ and $U$,
\[
    F = \frac{d w^3 \big[(1 - \gamma) (1 + l + l^2) + \gamma w (1 + l + l^2 + l^3)\big]}
    {1 + w + w^2 + \gamma w^3} ,
\]
which extends to $w = 1$ with $F = d$.
Let
\[
    g_w(q) = \max_{d \ge 0 , \, 1 + (1 - w) d \ge 0}
    \big(1 + P(F - 1)\big) \big(q - (1 - q) d\big) .
\]
The first factor is $1 - P(u)$.
Since $F \ge 0$ and $F = 0$ for $d = 0$, it is nonnegative, and it suffices to consider $d \le q / (1 - q)$.
For fixed $d$, the expression is affine and nondecreasing in $q$, so $g_w$ is convex and nondecreasing with $g_w(0) = 0$.
For $w = 1$, it is the function $g$ in \eqref{eq:shares:M2} in the real case, where $u > 1$ gives only negative values.

For $u_i < 1$, we have shown that
\[
    \frac{(P(m_i) - P(U)) \Delta x_i}{(S^1 - S^0) P(U)}
    = -\big(1 - P(u_i)\big) \frac{\Delta x_i}{S^1 - S^0}
    \ge -g_w(q_i) .
\]
For $u_i \ge 1$, the left side is nonnegative, since $(S^1 - S^0) P(U) > 0$.
We sum over the players and use $\sum_i \Delta x_i = S^1 - S^0$.
As in \eqref{eq:shares:M4}, the convexity of $g_w$ gives $\sum_i g_w(q_i) \le g_w(c) + g_w(1 - c)$.
To prove \eqref{eq:shares:sum}, it therefore suffices to show that
\begin{equation}\label{eq:shares:O2}
    g_w(c) + g_w(1 - c) \le 1 \qquad (0 \le w \le 2)
\end{equation}
with equality only for $w = 1$.
For $w = 1$, this inequality is \eqref{eq:shares:M3}.

\paragraph{Upper bounds for the two terms.}
Let
\begin{gather*}
    f = (1 + r^p) (1 - c) (1 + r) , \qquad g_* = (1 - t^p) c (1 - t) , \\
    \beta = 1 + \frac{2 (f + g_*)}{r f - t g_*} , \qquad
    \gamma = \frac{3 (\beta - 3)}{7 - \beta} , \\
    z = g_* \Big(1 + \frac{(\beta - 1) t}{2}\Big) , \qquad b = (1 - t^p) (1 - 2 c + c t) .
\end{gather*}
Then $\gamma \approx 0.05206$, and $\beta = 1 + Q''(1) / Q'(1)$.
We claim that for $0 \le w \le 2$,
\begin{equation}\label{eq:shares:O3}
\begin{split}
    g_w(c) &\le C_c(w) := 1 - b - z (w - 1) - 0.04 (w - 1)^2 , \\
    g_w(1 - c) &\le C_{1 - c}(w) := b + z (w - 1) + 0.017 (w - 1)^2 .
\end{split}
\end{equation}
The two bounds sum to $1 - 0.023 (w - 1)^2$, so \eqref{eq:shares:O3} implies \eqref{eq:shares:O2}.

By \eqref{eq:shares:O1}, the expressions in the definitions of $g_1(c)$ and $g_1(1 - c)$ have the values $1 - b$ and $b$ at $d = 1 + r$ and $d = 1 - t$, respectively, and their derivatives in $d$ vanish at these points.
We choose $\gamma$ such that their derivatives in $w$ also agree with those of the bounds.
Since $F_w(1, d) = d [1 + (\beta - 1) (1 - d) / 2]$, the derivatives in $w$ at the two points are $f [1 - (\beta - 1) r / 2]$ and $g_* [1 + (\beta - 1) t / 2] = z$, and by the choice of $\beta$ they sum to zero.

We now prove \eqref{eq:shares:O3} for all $w$ and $d$.
Let $C = C_q(w)$, let $s = 1 - q$, and let $D = q - s d$ be the second factor in the definition of $g_w(q)$.
Consider first $q = c$.
Since $C$ is concave in $w$, it is smallest at an endpoint, and $C > q$ for all $w$.
Hence \eqref{eq:shares:O3} can fail only if $F > 1$ and $D > 0$.
Consider next $q = 1 - c$.
Then $C > 0$, since the quadratic function has a negative discriminant.
Moreover, $F < 1$ for all $0 \le d \le q / s$.
For $w = 1$, this holds since $F = d$.
For $w \ne 1$, we have $w d \le 0.42$, so $\rho - 1 = w l - 1 = (w - 1) (1 - w d)$ has the same sign as $w - 1$, and thus $u > 0$.
Hence \eqref{eq:shares:O3} can fail only if $D > C$.
In both cases, consider the function
\[
    Y = \log D + p \log |F - 1| - \log |C - D|
\]
on the corresponding open set of pairs $(w, d)$.
If \eqref{eq:shares:O3} fails, then $Y$ has a positive maximum for $q = c$ or a negative minimum for $q = 1 - c$.

We first exclude most of the boundary.
For $d = 0$ or $w = 0$, we have $F = 0$, so \eqref{eq:shares:O3} holds there.
Where one of the logarithms is infinite, $Y$ tends to $-\infty$ for $q = c$ and to $+\infty$ for $q = 1 - c$.
If $l = 0$, which is possible only for $q = c$, then the derivative $F_d$ is zero and $Y_d < 0$, so we can increase $Y$ by decreasing $d$.
The only remaining part of the boundary is $w = 2$.

At a maximum or minimum in the interior, the derivatives of $Y$ vanish.
Up to positive factors, they are
\begin{equation}\label{eq:shares:O4}
    E_d = p D (C - D) F_d - s C (F - 1) , \qquad
    E_w = p (C - D) F_w - C' (F - 1) .
\end{equation}
The calculations below show that $E_d$ and $E_w$ have only one common zero in each of the two regions, which is the point with $w = 1$ that we found above, and there $Y = 0$.
At $w = 2$, a maximum for $q = c$ would satisfy $E_d = 0$ and $E_w \ge 0$, and a minimum for $q = 1 - c$ would satisfy $E_d = 0$ and $E_w \le 0$.
The calculations show that there is no such point.
This proves \eqref{eq:shares:O3} and hence uniqueness.

\paragraph{The finite calculations.}
The program \texttt{market\_unique.py} uses intervals whose endpoints it rounds outward to multiples of $10^{-22}$.
For the logarithm, it sums the odd terms of $2 \operatorname{atanh}((x - 1) / (x + 1))$ up to degree $25$, where the argument of $\operatorname{atanh}$ is at most $1 / 8$ in absolute value.
For the exponential function, it sums the terms up to degree $20$, where the argument is at most $1 / 3$ in absolute value.
In both cases, the remainder is smaller than the rounding unit by a comparison with a geometric series.
The program performs the following calculations.

\begin{enumerate}[label=(\roman*)]
\item For \eqref{eq:shares:O1}, let $E$ be the vector $(H - 1, H_p, H_r, H_t)$.
The program encloses the Jacobian matrix of $E$ on the cube of radius $10^{-11}$ around the given point.
It rounds the midpoint of this enclosure and inverts the resulting matrix in rational arithmetic, which gives a matrix $M$.
On the cube, the maximum absolute row sum of $I - M \, D E$ is less than one half.
At the center, $\|M E\|_\infty$ is less than half the radius.
Hence $x \mapsto x - M E(x)$ is a contraction of the cube, whose fixed point is the solution of \eqref{eq:shares:O1}.
To compare the exponents $p' \le 1$, the program evaluates $H$ or its second derivative on seven intervals of exponents, namely $[0.63, 0.70]$, five intervals below it, and one above it.
\item For each of the two values of $q$, the program repeatedly bisects rectangles of pairs $(w, d)$, starting from $[0, 2] \times [0, 5]$ for $q = c$ and $[0, 2] \times [0, 0.21]$ for $q = 1 - c$.
It uses the signs of $E_d$ and $E_w$ in \eqref{eq:shares:O4} to exclude common zeros, and at $w = 2$ the signs described above.
It also verifies that $F < 1$ for $q = 1 - c$.
The final partitions consist of $6{,}240$ and $816$ rectangles.
\item Near the known zeros, bisection does not suffice.
Within $10^{-5}$ of each of them in the maximum norm, the program encloses the entries of the Jacobian matrix of $(E_d, E_w)$ and shows that every matrix with entries in these intervals is nonsingular.
For two zeros in this box, the matrix of averages of the Jacobian along the segment between them has this property, so they are equal.
\end{enumerate}
All these calculations use intervals that contain the exact solution of \eqref{eq:shares:O1}.

\subsubsection{Sharpness}\label{app:shares:sharp}

We now show that no larger bounds suffice.
Consider a bound $c \in [0.82, 1)$ for which \eqref{eq:shares:M3} fails for all parameters, in the complex case or in the real case.
In the complex case, we construct a game and speeds such that some equilibrium has winning probabilities less than $c$ and is unstable.
In the real case, we construct a game with two such equilibria.

We first ignore the budget constraints and ask which changes in the expenditures satisfy the first equation in \eqref{eq:shares:M6} on a single battlefield.
If some combination of such changes with positive coefficients is zero for every player, we can use the coefficients as the total expenditures on the battlefields.
Then the second equation in \eqref{eq:shares:M6} holds as well.
If there is no such combination, we can separate the changes from zero by a linear functional.
We show that this functional can be chosen to have the form of $P$, and then it follows that \eqref{eq:shares:M3} holds for some parameters.

In the first case, we have to perturb the changes slightly.
For the complex case, we want to move an imaginary eigenvalue into the right half-plane, and for the real case, we want to replace infinitesimal changes by finite ones.
We therefore ask for changes whose convex hull contains a neighborhood of zero.

\paragraph{Changes on one battlefield.}
A \emph{type} is a pair $(m, \tau)$, where $m \in \mathbb C \setminus \{0\}$ and $\tau > 0$ in the complex case, and $m \in \R \setminus \{0\}$ and $\tau = 0$ in the real case.
Consider a battlefield with finitely many players whose types are given, where several players can have the same type.
Suppose that they win the battlefield with given positive probabilities $q_i \le c$ that sum to one.
Then the first equation in \eqref{eq:shares:M6} and $U = \sum_i d_i$ determine the changes $d_i$ uniquely, since
\[
    1 + \sum_i \frac{1 - 2 q_i}{1 + \ii (1 - q_i) \tau_i}
\]
has a positive real part.
Indeed, at most one of the numbers $1 - 2 q_i$ is negative, and it is larger than $-1$.
For a finite set of types that contains the types of these players, we record the changes as a vector with one entry for each type.
This entry is the sum of $d_i$ over the players of this type, and zero if there is no such player.

We view complex numbers as pairs of real numbers and distinguish two cases.
\begin{enumerate}[label=(\roman*)]
\item For some finite set of types, there are finitely many battlefields such that the convex hull of the corresponding vectors contains a neighborhood of zero.
This remains true if we change the vectors slightly.
\item For every finite set of types, there are numbers $f(m, \tau)$, not all zero, such that every battlefield with players of these types satisfies
\begin{equation}\label{eq:shares:M7}
    \sum_i \Re \big[\overline{f(m_i, \tau_i)} \, d_i\big] \ge 0 .
\end{equation}
Indeed, if (i) fails, then for finitely many battlefields there is a linear functional of norm one that is nonnegative on their vectors.
By compactness, one such functional works for all battlefields.
\end{enumerate}

\paragraph{From a convex combination to a game.}
Suppose that case (i) holds.
We first change the winning probabilities slightly such that all of them are less than $c$, by mixing them with uniform probabilities.
This is possible since every battlefield has at least two players and $c > 1 / 2$.
Zero is then a convex combination of the vectors in which every coefficient is positive.
Indeed, we can give every vector a small weight and cancel the resulting sum with the remaining weight, since the convex hull contains a neighborhood of zero.

In the complex case, we replace $\ii$ in the denominator of \eqref{eq:shares:M6} by $\ii + \zeta$ for a small $\zeta > 0$.
The vectors change only slightly, so there is still a convex combination with positive coefficients that is zero, and we use the coefficients as the total expenditures $S_j$.
Several players on the same battlefield can have the same type, and we want them to be different players in the game.
We therefore create several players of each type, so many that the players on each battlefield can be chosen to be different.
Then we replace each battlefield by one battlefield for every possible choice, and we divide its total expenditure equally among them.
By symmetry, $\sum_j S_j d_{ij}$ is the same for all players of a type, so it is zero.

We give player $i$ the speed $2 / \tau_i$ and the budget $\sum_j S_j q_{ij}$.
This budget is positive, since every type occurs on some battlefield if the convex hull contains a neighborhood of zero.
Her value for battlefield $j$ is $S_j / (1 - q_{ij})$ if $q_{ij} > 0$ and a sufficiently small positive number otherwise.
If every player spends $S_j q_{ij}$ on each battlefield $j$, then her marginal utility is one on the battlefields on which she spends and less than one on the others.
Hence these expenditures form a strictly complementary Nash equilibrium.
The numbers $S_j d_{ij}$ satisfy the equations for an eigenvector with the eigenvalue $\zeta + \ii$, and they are not all zero since every $m_i$ is nonzero.
Thus the equilibrium is unstable.

In the real case, we start with the total expenditure one on each battlefield, the values $v_i = 1 / (1 - q_i)$, and all Lagrange multipliers equal to one.
We then change the multipliers to $e^{-h m_i}$ for a small $h > 0$.
On a battlefield with $N$ players, the total and the winning probabilities become
\[
    S(h) = \frac{N - 1}{\sum_i e^{-h m_i} / v_i} , \qquad
    q_i(h) = 1 - \frac{e^{-h m_i} S(h)}{v_i} .
\]
For small $h$, the winning probabilities are still positive and less than $c$.
The derivative of the expenditure $S(h) q_i(h)$ at $h = 0$ is $(1 - q_i) m_i - (1 - 2 q_i) S'(0)$, which is the change $d_i$ in \eqref{eq:shares:M6}.
Thus for a sufficiently small $h > 0$, the vectors of the actual changes, divided by $h$, still have a convex combination with positive coefficients that is zero.
We multiply the expenditures and the values on each battlefield by its coefficient and introduce several players of each type as above, dividing both among the new battlefields.
Then each player has the same total expenditure before and after the change, which we use as her budget.
We again choose sufficiently small positive values for the battlefields on which a player does not spend.
Both profiles are then strictly complementary Nash equilibria of the same game.
They are different, since the multipliers are different.

\paragraph{Normalizing the functional.}
It remains to show that \eqref{eq:shares:M3} holds for some parameters in case (ii).
If we multiply all $m_i$ on a battlefield by the same complex number, all changes $d_i$ are multiplied by this number.
We use this symmetry to find a functional of a simple form.

We first consider a countable dense set $\mathcal T$ of types.
In the complex case, let it consist of all types for which $|m| \in \exp(\mathbb Q)$, $m / |m|$ is a root of unity, and $\tau$ is rational.
In the real case, we only require $|m| \in \exp(\mathbb Q)$.
Let $\tau_* = 1$ in the complex case and $\tau_* = 0$ in the real case.
We claim that there is a function $f$ on $\mathcal T$ that satisfies \eqref{eq:shares:M7} for all battlefields with types in $\mathcal T$ and
\begin{equation}\label{eq:shares:M8}
    f(\zeta m, \tau) = \zeta f(m, \tau) , \qquad
    \ell(f(1, \tau_*)) = 1 , \qquad\text{where}\quad \ell(z) = 3 \Re z - \Im z ,
\end{equation}
for all roots of unity $\zeta$ in the complex case and for $\zeta = \pm 1$ in the real case.

To prove this claim, we derive two bounds from \eqref{eq:shares:M7}.
First, consider $N$ players of the same type $(m, \tau)$ who win with equal probabilities.
Then $U = m / (1 + \ii \tau / N)$.
Let $\zeta = m / |m|$ and $\bar\zeta f(m, \tau) = X + \ii Y$.
Then \eqref{eq:shares:M7} is equivalent to $X \ge \tau Y / N$.
Letting $N$ tend to infinity gives $X \ge 0$, and $N = 2$ gives $2 X \ge \tau Y$.
For $\tau = \tau_*$, it follows that $\ell(\bar\zeta f(m, \tau_*)) = 3 X - Y$ is at least a positive constant times $|f(m, \tau_*)|$.

Second, consider two players with the types $(m, \tau)$ and $(m', \tau_*)$ who win with probabilities $4 / 5$ and $1 / 5$, respectively.
Solving \eqref{eq:shares:M6}, we obtain
\[
    d_1 = \frac{4 \big[(2 + \ii \tau_*) m + 3 m'\big]}{4 (2 + \ii \tau) (2 + \ii \tau_*) + 9} .
\]
Let $r \ge 0.9 |m|$, and let $m' = r \zeta$, where $\zeta$ ranges over the eighth roots of unity in the complex case and over $\pm 1$ in the real case.
Since $3 \cos(\pi / 8) > \sqrt5 / 0.9$, the convex hull of the corresponding values of $d_1$ contains a neighborhood of zero whose radius is a positive constant times $r$.
Moreover, $|d_2|$ is at most a constant times $r$.
We choose $\zeta$ such that $\Re[\overline{f(m, \tau)} d_1]$ is at most a negative constant times $r |f(m, \tau)|$.
Then \eqref{eq:shares:M7} gives
\begin{equation}\label{eq:shares:M9}
    |f(m, \tau)| \le C_\tau \max_\zeta |f(r \zeta, \tau_*)|
    \qquad\text{for } r \ge 0.9 |m| ,
\end{equation}
where the constant $C_\tau$ depends only on $\tau$.

We now write $\mathcal T$ as the union of an increasing sequence of finite sets $\mathcal T_1, \mathcal T_2, \ldots$, which we choose as follows.
Let $\Gamma_k = \{1, -1\}$ in the real case, and let $\Gamma_k$ consist of all roots of unity whose order divides $8 \cdot k!$ in the complex case.
These groups are finite and increase with $k$.
In the complex case, all of them contain the eighth roots of unity, and every root of unity belongs to $\Gamma_k$ for all sufficiently large $k$.
We enumerate $\mathcal T$, and we let $\mathcal T_k$ contain the first $k$ types $(m, \tau)$ in this enumeration.
For each of them, we also include finitely many types $(r, \tau_*) \in \mathcal T$ whose radii $r$ lead from $|m|$ to one, where each radius is at least $0.9$ times the previous one, and we use the same radii in all sets that contain $(m, \tau)$.
Finally, we include all types that we obtain by multiplying the first entries of all these types by elements of $\Gamma_k$.

For each $k$, consider a functional $f$ on $\mathcal T_k$ as in case (ii).
Since $f$ is not zero, \eqref{eq:shares:M9} shows that $f(\zeta, \tau_*) \ne 0$ for some $\zeta \in \Gamma_k$.
The average of $\bar\zeta f(\zeta m, \tau)$ over $\zeta \in \Gamma_k$ also satisfies \eqref{eq:shares:M7}, and it satisfies the first equation in \eqref{eq:shares:M8} for $\zeta \in \Gamma_k$.
By the first bound, $\ell$ is positive at its value for the type $(1, \tau_*)$, so we can multiply it by a positive constant such that the second equation holds.
By \eqref{eq:shares:M9}, its value at each type is then bounded by a constant that does not depend on $k$.
Passing to a subsequence for which the values at every type converge, we obtain a function on $\mathcal T$ as claimed, since every $\zeta$ in \eqref{eq:shares:M8} belongs to $\Gamma_k$ for all sufficiently large $k$.

\paragraph{Scaling.}
Let $\mathcal F$ be the set of all functions $f$ on $\mathcal T$ that satisfy \eqref{eq:shares:M7} and \eqref{eq:shares:M8}.
We have shown that $\mathcal F$ is nonempty.
It is convex, and by the two bounds it is compact with respect to pointwise convergence.
For $h \in \exp(\mathbb Q)$, consider the map
\[
    f \longmapsto \frac{f(h m, \tau)}{\ell(f(h, \tau_*))} .
\]
The denominator is positive by the first bound and by \eqref{eq:shares:M9}, applied to radii that lead from one to $h$.
These maps are continuous, they map $\mathcal F$ to itself, and they commute with each other.

We claim that they have a common fixed point.
By the Schauder--Tychonoff fixed-point theorem, each of these maps has a fixed point in every nonempty compact convex subset of $\mathcal F$ that it maps to itself.
Consider a fixed point $f_1$ of the map for some $h_1$, and let $\kappa_1 = \ell(f_1(h_1, \tau_*))$.
The functions $f \in \mathcal F$ with $f(h_1 m, \tau) = \kappa_1 f(m, \tau)$ for all types form a nonempty compact convex set, and all the other maps map this set to itself.
We repeat this step for the other countably many numbers $h$, each time starting from the set that we obtained in the previous step.
The resulting sets are nested, nonempty, and compact, so their intersection is not empty, and its elements are common fixed points.

For a common fixed point $f$, we have $f(h m, \tau) = \kappa(h) f(m, \tau)$ for a positive multiplicative function $\kappa$ on $\exp(\mathbb Q)$.
Hence $\kappa(h) = h^p$ for some real number $p$.
With \eqref{eq:shares:M8} it follows that
\[
    f(m, \tau) = w_\tau P(m) , \qquad P(m) = |m|^{p - 1} m ,
\]
where $w_\tau = f(1, \tau)$, and $p$ can still be nonpositive.
By continuity, \eqref{eq:shares:M7} then holds for this function and all $m \ne 0$.

\paragraph{Conditions on the parameters.}
Consider $N$ players of each of two types $(m, \tau)$ and $(m', \tau')$, who all win with probability $1 / (2 N)$.
As $N$ tends to infinity,
\[
    d_1 \longrightarrow \frac{m - m'}{2 + \ii (\tau + \tau')} , \qquad
    d_2 \longrightarrow \frac{m' - m}{2 + \ii (\tau + \tau')} ,
\]
since $U = N (d_1 + d_2)$ stays bounded.
Hence \eqref{eq:shares:M7} implies
\begin{equation}\label{eq:shares:M10}
    \Re \frac{\big(\overline{f(m, \tau)} - \overline{f(m', \tau')}\big) (m - m')}{2 + \ii (\tau + \tau')} \ge 0 .
\end{equation}

We first consider the complex case and let $m'$ tend to $m$.
If $w_\tau$ and $w_{\tau'}$ were different, then the leading term of the left side of \eqref{eq:shares:M10} would be linear in $m - m'$, so it would be negative for some directions.
Hence $w_\tau = w$ for all $\tau$, and by continuity, \eqref{eq:shares:M7} and \eqref{eq:shares:M10} hold for all real $\tau \ge 0$, including zero.

Next, we show that $\Re w > 0$.
By the first bound above, $\Re w \ge 0$.
Consider two players with the winning probabilities $4 / 5$ and $1 / 5$, $m_1 = 1$, $m_2 = \pm \ii$, and $\tau = 0$.
Solving \eqref{eq:shares:M6} gives $\Im(\overline{m_1} d_1 + \overline{m_2} d_2) = \pm 3 / 5$, so for a purely imaginary $w \ne 0$, \eqref{eq:shares:M7} would fail for one of the two signs.
Thus $\Re w > 0$.
We multiply $f$ by a positive constant such that $w = 1 - \ii k$.
The inequality $2 X \ge \tau Y$ that we derived above holds for all $\tau$, and hence $k \ge 0$.

For $\tau = \tau' = 0$ and positive real $m$ and $m'$, \eqref{eq:shares:M10} gives $p \ge 0$.
To derive \eqref{eq:shares:M1}, we let $m'$ tend to $m$ for $\tau = \tau'$.
For a change with the radial component $x$ and the tangential component $y$, \eqref{eq:shares:M10} becomes
\[
    (1 + k \tau) (p x^2 + y^2) - (k - \tau) (p - 1) x y \ge 0
\]
for all real $x$, $y$ and all $\tau \ge 0$.
If $p$ were zero, this would imply $k = \tau$ for every $\tau$, which is impossible.
Hence $p > 0$, and the inequality is equivalent to $1 + k \tau \ge |k - \tau| k_0$.
For $\tau = 0$, this gives $k k_0 \le 1$, and letting $\tau$ tend to infinity gives $k \ge k_0$, which proves \eqref{eq:shares:M1}.

In the real case, we multiply $f$ by a positive constant such that $w_0 = 1$, and \eqref{eq:shares:M10} again gives $p \ge 0$.
We exclude $p = 0$ below.

\paragraph{The inequality for $c$.}
Consider positive numbers $q_i \le c$ that sum to one, and let $m_i \ne 0$ and $\tau_i$ be arbitrary.
We determine the numbers $d_i$ from the first equation in \eqref{eq:shares:M6} with $U = 1$.
Their sum does not have to be one.
To correct this, we add $N$ players with winning probability zero, $\tau = 0$, and
\[
    m = 1 + \frac1N \Big(1 - \sum_i d_i\Big) .
\]
Their changes are $d = m - 1$, so all changes together sum to one.
Since we can approximate zero by small positive winning probabilities and reduce the other ones accordingly, \eqref{eq:shares:M7} also applies to this battlefield.
Letting $N$ tend to infinity, we obtain
\begin{equation}\label{eq:shares:M11}
    \sum_i \Re \big[(1 + \ii k) \big(1 - \overline{P(m_i)}\big) d_i\big] \le 1 ,
\end{equation}
with $k = 0$ in the real case.
We apply this to two players with the winning probabilities $c$ and $1 - c$.

In the real case, suppose that $p = 0$.
We let $m_1$ tend to zero from below and choose $m_2 = 1$.
Then the left side of \eqref{eq:shares:M11} tends to $2 (2 c - 1) > 1$, which is a contradiction.
Hence $p > 0$ in both cases, and \eqref{eq:shares:M11} also holds for $m_i = 0$ by continuity.
We can choose $m_1$ and $m_2$ independently, and in the complex case also the numbers $(1 - q_i) \tau_i$.
Taking the supremum on the left side of \eqref{eq:shares:M11} therefore gives \eqref{eq:shares:M3}.

This contradicts our assumption that \eqref{eq:shares:M3} fails for $c$, so case (i) holds.
Therefore no bound larger than $c_{\rm dyn}$ or $c_{\rm stat}$ suffices for the respective claim.

\paragraph{Almost every trajectory does not converge.}
Finally, we prove the statement about almost every initial profile in part~(ii) of the theorem.
Given a bound larger than $c_{\rm dyn}$, we apply the construction to a smaller number $c$ with $c_{\rm dyn} < c < c_{\rm stat}$, which exists by the bounds in \cref{app:shares:numbers}.
By \cref{app:shares:uniqueness}, the resulting equilibrium is unique.
The linearization at this equilibrium has an eigenvalue with positive real part.
It can also have eigenvalues with real part zero, so we cannot directly use the argument from \cref{sec:failure:hopf}.

We first show that the profiles whose trajectories stay close to the equilibrium at all future times form a set of measure zero.
By strict complementarity, the dynamics extend smoothly to a neighborhood of the equilibrium in the space of all $x$ that satisfy the budget constraints, even if some expenditures at the equilibrium are zero.
We split this space into the sum of two subspaces that are invariant under the linearization, where the first one, $E_1$, corresponds to the eigenvalues with positive real parts and the second one, $E_2$, to all others.
We can choose norms on them such that during one unit of time, the linearized dynamics increase the norm of every vector in $E_1$ by a factor of at least $\kappa > 1$ and that of every vector in $E_2$ by a factor less than $\kappa$.
Consider two profiles close to the equilibrium such that their difference has a component in $E_1$ that is at least as large as the one in $E_2$.
If the neighborhood is sufficiently small, then this is still true after one unit of time, and the component in $E_1$ has increased by a constant factor larger than one.
Hence the two trajectories cannot both stay in the neighborhood.
The set of profiles whose trajectories stay there is therefore part of the graph of a Lipschitz function from a subset of $E_2$ to $E_1$, which has measure zero.

If all initial expenditures are positive, they stay positive at every finite time.
The best responses are locally Lipschitz continuous at such profiles, so for every integer $T \ge 0$, the initial profiles whose trajectories stay in the neighborhood after time $T$ also form a set of measure zero.
By \cref{lem:blotto:limits}, a trajectory from an initial profile with positive expenditures can converge only to a Nash equilibrium, and hence only to this one.
Therefore the trajectories from almost every such profile do not converge.

\subsubsection{Numerical Bounds}\label{app:shares:numbers}

The program \texttt{market\_cap.py} verifies the decimal bounds on $c_{\rm dyn}$ and $c_{\rm stat}$ as follows.

\paragraph{The complex case.}
For $u = R e^{\ii \theta}$, let
\[
    X = (1 - q) R^{p + 1} + 1 - 2 q , \qquad
    Y = (1 - 2 q) R^p + (1 - q) R , \qquad
    Z = (1 - 2 q) R^p - (1 - q) R .
\]
Maximizing the expression in \eqref{eq:shares:M2} over $\theta$ gives
\[
    \frac{-(1 + k \nu) X + \sqrt{(1 + k \nu)^2 Y^2 + (\nu - k)^2 Z^2}}{1 + \nu^2} .
\]

For $c = 0.829850$, the program uses $p = 9 / 11$ and $k = 0.1005038$.
These parameters satisfy \eqref{eq:shares:M1}, since $k_0^2 = 1 / 99 \le k^2$ and $k \le 1$.
It substitutes $R = t^{11}$ and shows that $g(c) \le 0.9927195$ and $g(1 - c) \le 0.00728$, which gives \eqref{eq:shares:M3}.
Let $G$ be one of these bounds.
Then $G (1 + \nu^2) + (1 + k \nu) X$ is positive.
For $q = 1 - c$, this is clear, and for $q = c$, where $1 - 2 q < 0$, it follows from the discriminant of the quadratic function of $\nu$ at $t = 0$.
The difference between the square of this expression and the radicand is a polynomial in $t$ and $\nu$ of degree $40$ in $t$ and $4$ in $\nu$.
To show that such a polynomial is nonnegative for all $t, \nu \ge 0$, the program substitutes $t = x / (1 - x)$ and $\nu = y / (1 - y)$ and clears the denominators.
The Bernstein coefficients of the resulting polynomial on the unit square are the original coefficients divided by $\binom{40}{i} \binom{4}{j}$.
The program bisects the square with de Casteljau's algorithm until all coefficients are nonnegative, which leads to $34$ and $502$ rectangles for the two bounds, respectively.

For $c = 0.829851$, the program shows that \eqref{eq:shares:M3} fails for all parameters.
It uses $\nu = 0$ and the radii $R = 1.197$ for $q = c$ and $R = 0.897$ for $q = 1 - c$, and it replaces $k^2$ by the lower bound $k_0^2 = (1 - p)^2 / (4 p)$.
The sum of the two resulting numbers exceeds one for all $0 < p \le 6$, and \eqref{eq:shares:M1} implies $p < 6$.
The program divides $[0, 6]$ by repeated bisection into $784$ intervals.
At each endpoint, it computes integer lower and upper bounds on $10^{18} R^p$.
At the midpoint of an interval, $R^p$ is the geometric mean of the values at the endpoints, so it suffices to compute integer square roots.
On each interval, it bounds the powers by their values at the endpoints, $k_0^2$ by its value at the point closest to one, and the squares of affine functions by their minima.

\paragraph{The real case.}
The bounds on $c_{\rm stat}$ follow from \cref{app:shares:uniqueness}, but the program also verifies them directly.
For $c = 0.832376$, it uses $p = 53 / 80$ and $u = \pm t^{80}$ with $t \ge 0$.
With the bounds $G = 0.9943085$ for $q = c$ and $G = 0.005691$ for $q = 1 - c$, the inequality to verify is
\[
    G + 1 - 2 q \mp (1 - 2 q) t^{53} \mp (1 - q) t^{80} + (1 - q) t^{133} \ge 0 .
\]
The same method as above, now for polynomials in one variable, uses $14$ intervals for $u = -t^{80}$ and $2$ for $u = t^{80}$ if $q = c$, and $1$ and $16$ intervals if $q = 1 - c$.

For $c = 0.832377$, it uses $u = -r$ for $q = c$ and $u = w$ for $q = 1 - c$, where $w = 0.898375$, and shows that for every $p > 0$, one of the choices $r \in \{0.94, 0.983375, 1\}$ satisfies
\[
    (1 + r^p) \big(2 c - 1 - (1 - c) r\big) + (1 - w^p) (c w + 1 - 2 c) > 1 .
\]
For $0 \le p \le 1$, it divides the range of $p$ into $58$ intervals and bounds the powers as above.
For $p \ge 1$, the choice $r = 1$ works, since the first term is then constant and the second one is increasing in $p$.
This completes the proof of \cref{thm:shares}.

\section{Cournot Competition and Charitable Giving}\label{app:further:other}

This section contains the proofs for \cref{sec:inv:market,sec:budget:gifts}, except that of \cref{thm:future:markets}, which is in \cref{app:thm:future:power:proof}.

\subsection{Proof of Theorem~\ref{thm:cournot}}\label{app:thm:cournot:proof}
\begin{proof}
As in \cref{sec:inv:market}, we divide firm $i$'s marginal profit by the price, which gives $1 - \nu p_i - c_i'(x_i) / P(S)$ with $p_i = x_i / S$.
Let $s$ be the total output of the other firms.
For $s > 0$, the normalized marginal profit is strictly decreasing in the firm's own output.
Hence the best response is zero if $P(s) \le c_i'(0)$, and otherwise it is the unique zero of the normalized marginal profit.
The best responses are bounded, since the marginal revenue is at most $P(S)$, which tends to zero as $S$ grows, whereas the marginal cost is bounded below by a positive constant at all outputs above any given positive level.

We also need the best responses for $s = 0$.
If $\nu < 1$, the best response against $s = 0$ is the positive monopoly output, and the best responses are continuous at $s = 0$, since the revenue is continuous.
If $\nu \ge 1$, the best response tends to zero as $s$ tends to zero, since for a positive limit the normalized marginal profit would tend to a number less than $1 - \nu \le 0$.
In this case, no positive output maximizes the firm's profit against $s = 0$, but we let $b_i(0) = 0$ to extend the best response continuously.

\paragraph{The equilibrium for $n > \nu$.}
Let $m_i(T, p) = 1 - \nu p - c_i'(Tp) / P(T)$, which is strictly decreasing in $p$.
At an equilibrium with total output $T$, the share of firm $i$ is zero if $m_i(T, 0) \le 0$, one if $m_i(T, 1) \ge 0$, and otherwise the unique $p \in (0, 1)$ with $m_i(T, p) = 0$.
This share is a continuous function of $T$, and it is strictly decreasing as long as it is strictly between zero and one.
As $T$ tends to zero, it tends to $\min\{1, 1 / \nu\}$, and as $T$ tends to infinity, it tends to zero.
Since $n > \nu$, the sum of the shares is therefore larger than one for small $T$ and smaller than one for large $T$, so it is equal to one for some $T$.

Suppose that the sum is equal to one for more than one value of $T$.
Then it is equal to one on an interval, on which every share is zero or one.
Thus one share is one and the others are zero, which requires $\nu < 1$.
A firm whose competitors produce nothing chooses the monopoly output, so only the upper endpoint of the interval gives an equilibrium.
Hence the equilibrium total is unique, and so is the equilibrium.

\paragraph{Convergence for $n > \nu$.}
The normalized marginal profit $m_i(T, p)$ is strictly decreasing in $p$ and, for $p > 0$, also in $T$.
As we explained in \cref{sec:inv:market}, this gives \eqref{eq:slopes}.
To apply \cref{thm:inv}, we also have to show that the total output stays away from zero.

If $\nu < 1$, the best responses against small totals are close to the positive monopoly outputs, so $S$ is bounded away from zero after some time.
Suppose now that $1 \le \nu < n$, and choose $K > 1 / (n - 1)$ with $\nu K / (1 + K) < 1$.
If $s > 0$ is sufficiently small, the normalized marginal profit at the output $K s$ is positive, since the share is then $K / (1 + K)$ and the marginal cost is negligible compared with the price.
Hence $b_i(s) > K s$.
Let $W = \sum_i x_i / a_i$, so that $\amin W \le S \le \amax W$.
For sufficiently small positive $S$,
\[
    \dot W = \sum_i b_i - S \ge [K (n - 1) - 1] S > 0 .
\]
Thus $W$ and $S$ stay bounded away from zero, however different the speeds are.

If $\nu \ge 1$, we also have to exclude limit points at which only one firm produces.
As in the proof of \cref{thm:contest}, consider a complete trajectory in the limit set through such a profile.
The other firms' outputs would be zero at all earlier times, so the remaining firm would move toward $b_i(0) = 0$, and its output would grow without bound backward in time.
Hence the total output of each firm's competitors is eventually bounded away from zero.
Therefore \cref{thm:inv} gives convergence.
The limit is a Nash equilibrium, since the best responses at the limit maximize the firms' profits.

\paragraph{Vanishing output for $n \le \nu$.}
If $n \le \nu$, then $\nu > 1$.
A firm's share is less than $1 / \nu$ at a positive best response, so $b_i(s) < s / (\nu - 1)$ for every $s > 0$.
With $W$ as above, we obtain
\[
    \dot W = \sum_i b_i - S \le -\frac{\nu - n}{\nu - 1} S ,
\]
with strict inequality if $S > 0$.
By continuity, $\dot W$ is bounded above by a negative constant on every compact set of profiles with positive totals.
Hence $S$ tends to zero, also if $n = \nu$.

\paragraph{Market shares and the rate at which output vanishes.}
Suppose that $n \le \nu$.
At low output, the marginal costs are negligible, and the best responses are almost linear.
We therefore compare the dynamics with a linear system.
For small $s_i > 0$, the best response $b_i = b_i(s_i)$ is positive, and the first-order condition gives
\[
    r_i := s_i - (\nu - 1) b_i = A^{-1} c_i'(b_i) (s_i + b_i)^{\nu + 1}
    = O(s_i^{\nu + 1}) ,
\]
since $b_i \le s_i / (\nu - 1)$ and the marginal costs are bounded near zero.

There is a unique $\lambda \in [0, \amin)$ such that
\begin{equation}\label{eq:cournot:shares}
    v_i = \frac{a_i}{\nu a_i - (\nu - 1) \lambda} , \qquad \sum_i v_i = 1 .
\end{equation}
Indeed, the sum increases strictly with $\lambda$, from $n / \nu \le 1$ at $\lambda = 0$ to a value larger than one at $\lambda = \amin$, where the term of a slowest firm equals one.
In particular, $\lambda = 0$ if and only if $n = \nu$.
For $\lambda > 0$, the fraction in \eqref{eq:cournot:shares} decreases strictly with $a_i$, so a firm that adjusts more slowly has a larger $v_i$.
We show that the market shares converge to these numbers.

Let $D = \diag(a_i)$ and $B = D (\one \one^\top - \nu I) / (\nu - 1)$.
Then
\[
    \dot x = B x - \frac{D r}{\nu - 1} , \qquad B v = -\lambda v .
\]
The first equation follows from $b_i = (s_i - r_i) / (\nu - 1)$, and the second one from \eqref{eq:cournot:shares}.
If we add a large multiple of the identity to $B$, all entries become positive.
Since $v$ is a positive eigenvector, the Perron--Frobenius theorem shows that $B$ has a positive left eigenvector $l$ for the eigenvalue $-\lambda$, which we normalize such that $l^\top v = 1$, and that all other eigenvalues of $B$ have real parts less than $-\lambda$.
The number $m = l^\top x$ is bounded above and below by positive constants times $S$, and
\[
    \frac{\dot m}{m} = -\lambda - \frac{l^\top D r}{(\nu - 1) m} = -\lambda + O(S^\nu) .
\]
The vector $z = x / m - v$ satisfies $l^\top z = 0$.
It solves a linear differential equation with the matrix $B + \lambda I$ and an additional term that tends to zero, since $x / m$ is bounded.
On the invariant subspace of vectors $z$ with $l^\top z = 0$, all eigenvalues of $B + \lambda I$ have negative real parts.
Hence $z$ tends to zero, so $S / m$ tends to one and $x_i / S$ tends to $v_i$.
If $n < \nu$, the bound on $\dot W$ shows that $S$ decays exponentially, so $S^\nu$ is integrable and $e^{\lambda t} S(t)$ has a positive limit.
If all speeds are equal to $a$, the exponent is $\lambda = a (\nu - n) / (\nu - 1)$.

For $n = \nu$, the rate at which the output vanishes depends on the costs.
Suppose that $c_i'(x) \sim k_i x^{\beta_i}$ near zero with $k_i > 0$ and $\beta_i \ge 0$.
Let $\beta = \min_i \beta_i$, $d = n + \beta$, $h = n / \sum_i a_i^{-1}$, and $\bar k = \sum_{i \colon \beta_i = \beta} k_i / (A n^\beta)$.
Then $b_i \sim S / n$, $s_i + b_i \sim S$, and $Q := h W \sim S$.
Since $-(n - 1) \dot Q = h \sum_i r_i \sim h \bar k Q^{1 + d}$, integrating the derivative of $Q^{-d}$ gives
\[
    S(t) \sim \left(\frac{d h \bar k}{n - 1} t\right)^{-1/d} .
\]
Since $d = n + \beta$ can be arbitrarily large, there is no $\theta > 0$ such that $S(t) = O(t^{-\theta})$ for all cost functions.

\paragraph{Gains from deviating when output vanishes.}
Let $p_i = x_i / S$, where $S$ is the current total output.
If firm $i$ changes its output to $S y$ and the other firms do not change theirs, its revenue is
\[
    A S^{1 - \nu} \frac{y}{(1 - p_i + y)^\nu} .
\]

Suppose first that $n < \nu$.
Then $p_i$ tends to $v_i$, and $v_i > 1 / \nu$ by \eqref{eq:cournot:shares}, since $\lambda > 0$.
The fraction has its unique maximum at $y = (1 - p_i) / (\nu - 1)$, which tends to a number less than $v_i$.
If the firm reduces its output accordingly, the fraction increases by an amount that is bounded away from zero, and the firm also saves production costs.
Since $v_i < 1$, the maximum of the fraction stays bounded.
Thus the Nash gap is of order $S^{1 - \nu}$, which tends to infinity.

Suppose now that $n = \nu$, and consider general costs as in \cref{thm:cournot}, without the assumption $c_i'(x) \sim k_i x^{\beta_i}$.
Both $x_i / S$ and $b_i / S$ tend to $1 / n$.
At $p_i = y = 1 / n$, the second derivative of the fraction in $y$ is negative, and each derivative with respect to the firm's output contributes a factor $1 / S$.
Since the second derivatives of the costs are bounded near zero, a Taylor expansion at each best response gives, for the Nash gap $G_{\one}$ with unit weights and large $t$,
\begin{equation}\label{eq:cournot:vanishing}
    G_{\one}(x(t)) \asymp S^{-n - 1} \sum_i (b_i - x_i)^2 .
\end{equation}
Here and below, $f \asymp g$ means that $f$ is bounded above and below by positive constants times $g$.

To bound the differences $b_i - x_i$, we first show that the positive velocities decay exponentially.
In the equation $s_i - (n - 1) b_i = A^{-1} c_i'(b_i) (s_i + b_i)^{n + 1}$, the two partial derivatives of the right side are nonnegative and tend to zero.
Thus implicit differentiation gives $0 \le b_i'(s_i) \le 1 / (n - 1)$ for small $s_i$.
Since $\dot W < 0$, at least one firm has a negative velocity.
Let $U = \max_i [\dot x_i]_+$.
If $U > 0$, then every firm that attains the maximum satisfies
\[
    \ddot x_i = a_i \Big(b_i'(s_i) \sum_{j \ne i} \dot x_j - \dot x_i\Big)
    \le a_i \Big(\frac{n - 2}{n - 1} U - U\Big) ,
\]
since at least one of the other firms has a negative velocity.
If $U = 0$, a firm with zero velocity has a nonpositive acceleration by the same formula.
Thus the upper right derivative of $U$ is at most $-\amin U / (n - 1)$, and $U = O(e^{-c t})$ for some $c > 0$.

Next, we bound the negative velocities by means of $\dot W$.
Let $M(t) = \sum_i c_i'(b_i(s_i(t)))$.
Since $s_i + b_i \sim S$, $W \asymp S$, and $-(n - 1) \dot W = \sum_i r_i$, we have
\[
    -\dot W \asymp S^{n + 1} M(t) , \qquad
    \ddt W^{-n} \asymp M(t) .
\]
Since $M$ is bounded, $S \ge c' t^{-1/n}$ for some $c' > 0$.
Moreover, $\dot M \le C U$, since the costs are convex, $b_i'$ is bounded, and $\dot s_i \le (n - 1) U$.
Thus $M(\tau) \ge M(t) - C e^{-c t / 2}$ for $t / 2 \le \tau \le t$.
Integrating the second relation over $[t / 2, t]$ therefore gives $M(t) = O(1 / (t S^n))$, and hence $-\dot W = O(S / t)$.
The sum of the absolute velocities is at most a constant times $U - \dot W$, and $U = O(e^{-c t}) = O(S / t)$, so $\sum_i |b_i - x_i| = O(S / t)$.
By \eqref{eq:cournot:vanishing}, the Nash gap is $O(S^{1 - n} / t^2) = O(t^{-1 - 1/n})$.
For linear costs, this order is attained, since then $S \asymp t^{-1/n}$ and $\sum_i |b_i - x_i| \ge -\dot W \asymp S^{n + 1}$.
\end{proof}

\subsection{Proof of Theorem~\ref{thm:gifts}}\label{app:gifts}

\begin{proof}
We first compare the best responses to different gifts of the other donors and show that the equilibrium totals are unique.
We then prove that the gifts converge from initial profiles close to the set of Nash equilibria.
Finally, we show that in all other cases of the theorem, the trajectories reach a neighborhood of this set.

\paragraph{Best responses.}
Consider part~(i).
Let $q_{ij} = -V_{ij}'$, which is an increasing function with a slope between $h$ and $H$, and extend it linearly with a positive slope beyond the range of feasible totals.
We call $q_{ij}(S_j)$ donor $i$'s marginal cost on project $j$.
Let $s_{ij} = S_j - x_{ij}$.
By strict concavity, donor $i$'s best response is unique, and it is
\begin{equation}\label{eq:gifts:response}
    b_{ij} = \big(q_{ij}^{-1}(\lambda_i) - s_{ij}\big)_+ \qquad (j \in J_i) ,
\end{equation}
where $\lambda_i$ is chosen such that she spends her budget.
Thus after her best response, her marginal cost is $\lambda_i$ on the projects to which she gives and at least $\lambda_i$ on the others.

Consider the best responses $b_i$ and $b_i'$ to two profiles of the other donors with the multipliers $\lambda_i \ge \lambda_i'$.
By \eqref{eq:gifts:response}, $b_{ij}' - b_{ij} \le (s_{ij} - s_{ij}')_+$ for every $j$.
Since both best responses have the same sum, we obtain
\begin{equation}\label{eq:gifts:lipschitz}
    \|b_i - b_i'\|_1 = 2 \sum_j (b_{ij}' - b_{ij})_+ \le 2 \sum_j (s_{ij} - s_{ij}')_+ .
\end{equation}
In particular, the best responses are Lipschitz continuous.
Hence a Nash equilibrium exists by Brouwer's theorem.

\paragraph{The equilibrium totals.}
At an equilibrium with totals $S$, donor $i$ gives only to projects at which $q_{ij}(S_j)$ attains its minimum $\lambda_i$ over $J_i$.
To compare the totals $S$ and $S'$ at two equilibria, let $A$ be the set of projects with $S_j' > S_j$.
If $\lambda_i' \le \lambda_i$, then donor $i$ gives nothing to $A$ at the second equilibrium.
If $\lambda_i' > \lambda_i$, then she gives nothing outside $A$ at the first one.
In both cases, her gifts to $A$ are not larger at the second equilibrium, so $A$ is empty.
By symmetry, the totals are equal.
This argument uses only that every $q_{ij}$ is strictly increasing.

Let $S^*$ be the equilibrium totals, and let
\[
    \lambda_i^* = \min_{j \in J_i} q_{ij}(S_j^*) , \qquad
    E_i = \{j \in J_i : q_{ij}(S_j^*) = \lambda_i^*\} .
\]
The Nash equilibria are exactly the profiles with totals $S^*$ in which every donor $i$ gives only to projects in $E_i$.
The uniqueness of the totals also follows from the generalized Leontief model of Brandt, Greger, Segal-Halevi, and Suksompong~\cite[Appendix~A.2]{brandt2025coordinating}, since a donor who maximizes $\min_{j \in J_i} q_{ij}(S_j)$ has the same best responses.

\paragraph{Contraction near the set of Nash equilibria.}
We can assume that $m \ge 2$.
Let $Z_j = S_j - S_j^*$ be the excess funding of project $j$, let $\Delta_i = b_i - x_i$, and let $u_i = \sum_{j \notin E_i} x_{ij}$ and $U = \sum_i u_i$.
For a vector $z$ indexed by the projects and a set $A$ of projects, let $z(A) = \sum_{j \in A} z_j$.

We look for a set $A$ of projects whose excess funding is larger than that of every other project by a constant factor.
Then donors who can give to projects outside $A$ want to move money out of $A$.
To find such a set, we maximize the excess funding of $A$ divided by a function of its size.
Let
\[
    \gamma = \frac{h}{4 H} , \qquad
    w_k = \sum_{l = 0}^{k - 1} \gamma^l , \qquad
    L = \max_{\varnothing \ne A \subseteq \{1, \ldots, m\}} \frac{Z(A)}{w_{|A|}} .
\]
Since $Z$ sums to zero, $(1 - \gamma) \|Z\|_1 / 2 \le L \le \|Z\|_1 / 2$.
Suppose that $L > 0$.
Let $A$ be a set at which the maximum is attained, and let $k = |A|$ and $\delta = \gamma^{k - 1} L$.
Then $k \le m - 1$.
Comparing $A$ with the sets that we obtain by removing or adding one project gives
\[
    Z_j \ge \delta \quad (j \in A) , \qquad Z_j \le \gamma \delta \quad (j \notin A) .
\]

We consider profiles at which $b_{ij} = 0$ for every donor $i$ and every $j \notin E_i$.
By continuity, this holds in a neighborhood of the compact set of Nash equilibria, since $q_{ij}(S_j^*) > \lambda_i^*$ for $j \notin E_i$.
If $E_i \subseteq A$, then $\Delta_i(A) \le B_i - x_i(E_i) = u_i$.
We claim that for every other donor,
\begin{equation}\label{eq:gifts:out}
    \Delta_i(A) \le u_i - \gamma \min\{\delta, x_i(A)\} .
\end{equation}

To prove this, suppose first that $\lambda_i \le \lambda_i^* + h \delta / 2$.
If she gives a positive amount to a project $j \in A$ at her best response, then $j \in E_i$, and the total after her best response is $q_{ij}^{-1}(\lambda_i) \le S_j^* + \delta / 2 \le S_j - \delta / 2$.
Hence she reduces her gift to every project in $A$ by at least $\min\{x_{ij}, \delta / 2\}$, which implies \eqref{eq:gifts:out}.
Suppose now that $\lambda_i > \lambda_i^* + h \delta / 2$.
After her best response, the total on every project $j \in E_i \setminus A$ is at least $S_j^* + h \delta / (2 H) = S_j^* + 2 \gamma \delta$, even if she gives nothing to it.
Since $Z_j \le \gamma \delta$, she increases her gift to this project by at least $\gamma \delta$.
Her gifts outside $E_i$ decrease by at most $u_i$ in total.
Since her budget is fixed, this also implies \eqref{eq:gifts:out}.

The donors with $E_i \subseteq A$ have a total budget of at most $S^*(A)$, since they give only to $A$ at an equilibrium.
Hence the other donors currently give at least $Z(A) = w_k L \ge \delta$ to $A$.
We multiply the bounds on $\Delta_i(A)$ by $a_i$ and add them.
Since $1 / w_k \ge 1 - \gamma$ and $k \le m - 1$, we obtain at almost every time
\[
    \dot L \le -c L + \amax U , \qquad \dot U \le -\amin U , \qquad
    c = \amin (1 - \gamma) \gamma^{m - 1} .
\]
This also holds at almost every time with $L = 0$, since $L \ge 0$ and hence $\dot L = 0$ wherever the derivative exists.
For $K \ge \amax / (\amin - c)$, the function $L + K U$ decays exponentially with exponent $c$.
It is zero exactly on the set of Nash equilibria, so trajectories that start sufficiently close to this set stay in the region that we consider.
If $E_i = J_i$ for every $i$, this region contains all profiles, and the argument applies to every trajectory.

\paragraph{Convergence to a single equilibrium.}
We now bound the changes in the individual gifts.
If $\lambda_i \ge \lambda_i^*$, then on every project in $E_i$ the total after donor $i$'s best response is at least $S_j^*$, so she reduces her gift by at most $(Z_j)_+$.
If $\lambda_i \le \lambda_i^*$, she increases each of her gifts by at most $(-Z_j)_+$.
Since her budget is fixed and she gives nothing outside $E_i$ at her best response, we have in both cases
\[
    \|\Delta_i\|_1 \le \|Z\|_1 + 2 u_i .
\]
Integrating the velocities, we see that the gifts converge to a single equilibrium, and that the distance to it is $O(e^{-c t})$.

To bound the Nash gap, we expand the benefits around the equilibrium totals.
For the projects in $E_i$, the linear terms have the same coefficient, and the changes in the gifts to them sum to $u_i$.
The other changes have absolute values that sum to $u_i$.
Hence the linear terms contribute $O(u_i)$, and donor $i$'s gain is $O(e^{-2 c t} + e^{-\amin t})$.

This proves the statements in part~(i) about initial profiles close to the set of Nash equilibria.
It also proves global convergence under the first condition, i.e., if $E_i = J_i$ for every $i$.

\paragraph{Forests and two projects.}
Suppose that the graph of eligible pairs is a forest.
Then there are continuous increasing functions $f_i$ for the donors and $g_j$ for the projects such that $f_i \circ q_{ij} = g_j$ for every eligible pair.
To construct them, we choose the identity for one vertex of each tree and extend this choice along the edges, composing with $q_{ij}$ or its inverse.
Consider the convex function
\[
    \Phi(x) = \sum_j \int_0^{S_j} g_j(v) \dd v .
\]
Its derivative in $x_{ij}$ is $g_j(S_j) = f_i(q_{ij}(S_j))$.
Since $f_i$ is increasing, donor $i$'s best response minimizes $\Phi$ over her own gifts, and it is the only minimizer.
By convexity,
\[
    \dot \Phi \le \sum_i a_i \big(\Phi(b_i, x_{-i}) - \Phi(x)\big) ,
\]
which is negative unless the profile is an equilibrium.
Hence every limit point is an equilibrium, so the trajectory enters the neighborhood that we considered above and converges.

Suppose now that there are two projects.
Since $S_1 + S_2$ is constant, each donor with two eligible projects has an ideal total $\theta_i$ for the first project, and her best response brings $S_1$ as close to $\theta_i$ as possible.
For all other donors, let $\theta_i = 0$.
Then each donor's best response is the unique minimizer of $S_1^2 / 2 - \sum_i \theta_i x_{i1}$ over her own gifts, and we can use this function in place of $\Phi$.

\paragraph{Two donors.}
We measure the distance between two profiles $x$ and $x'$ by $\max_i \|x_i - x_i'\|_1$.
With two donors, $s_{1j} = x_{2j}$ and $s_{2j} = x_{1j}$.
Since each donor's budget is fixed, \eqref{eq:gifts:lipschitz} gives $\|b_1 - b_1'\|_1 \le \|x_2 - x_2'\|_1$ and $\|b_2 - b_2'\|_1 \le \|x_1 - x_1'\|_1$.
It follows that the distance between two trajectories does not increase.

We use this to show that every limit point is an equilibrium.
Fix $\sigma > 0$.
The distance between $x(t)$ and $x(t + \sigma)$ does not increase in $t$, so it converges to a number $D$.
By continuity, this distance is equal to $D$ at all times along every complete trajectory $x$ in the limit set.
Suppose that at time zero it is attained by donor $i$, and choose a linear functional $\phi$ with $|\phi(z)| \le \|z\|_1$ and $\phi(x_i(\sigma) - x_i(0)) = D$.
By \eqref{eq:average}, $x_i(\sigma) - x_i(0)$ is a weighted average of the past differences $b_i(t + \sigma) - b_i(t)$ with $t \le 0$, whose norms are at most $D$.
Therefore $\phi$ has the value $D$ on all of these differences, and hence also on $x_i(t + \sigma) - x_i(t)$ for all $t \le 0$.
Adding these values for $t = -\sigma, -2 \sigma, \ldots$ gives $\phi(x_i(0) - x_i(-l \sigma)) = l D$ for every positive integer $l$.
Since the gifts are bounded, $D = 0$.
As $\sigma$ is arbitrary, all points of the limit set are stationary, and the trajectory converges as before.
This completes the proof of part~(i).

\paragraph{CES preferences and fixed proportions.}
In part~(ii), the best response in \eqref{eq:gifts:level} is unique, since the sum in the budget equation is continuous in $t_i$ and strictly increasing once it is positive.
For fixed proportions, raising all ratios to $t_i$ requires the entire budget.
For CES preferences, the marginal benefit at a total of $d_{ij} t_i$ is $t_i^{-\alpha_i}$ on every project.
As we explained in \cref{sec:budget:gifts}, suitable quadratic benefits give the same best responses.
Hence part~(i) shows that the equilibrium totals are unique and that the gifts converge exponentially if they are close to the set of Nash equilibria.

To see that every trajectory comes close to this set, we use the potential function of Brandt, Greger, Segal-Halevi, and Suksompong~\cite[equation~(5)]{brandt2025coordinating}.
Up to its sign and an additive constant, it is
\[
    \Phi(x) = \sum_j S_j (\log S_j - 1) - \sum_i \sum_{j \in J_i} x_{ij} \log d_{ij} ,
\]
which extends continuously to $S_j = 0$.
We first show that the totals are bounded away from zero.
For an eligible pair, \eqref{eq:gifts:level} gives $t_i \ge B_i / \sum_{k \in J_i} d_{ik}$.
Hence $b_{ij} \ge (c_{ij} - S_j)_+$ with $c_{ij} = d_{ij} B_i / \sum_{k \in J_i} d_{ik}$, and therefore
\[
    \dot S_j \ge a_i (c_{ij} - S_j)_+ - \amax S_j .
\]
Every project is eligible for some donor, so after any positive time, all totals stay bounded away from zero.
Then the derivative of $\Phi$ in $x_{ij}$ is $\log(S_j / d_{ij})$, so each donor's best response is the unique minimizer of the convex function $\Phi$ over her own gifts.
As for forests, $\Phi$ decreases unless the profile is an equilibrium, and every limit point is an equilibrium.
Thus the gifts converge exponentially.

All equilibrium totals are positive, and the original utilities, including the minimum for fixed proportions, are Lipschitz continuous in the totals near them.
Hence the Nash gap decays exponentially as well.
If a CES utility is $-\infty$ at the initial profile, this holds from any positive time on.
\end{proof}

\paragraph{The exponent depends on the game.}
Even with unit speeds, no positive exponent for the distance holds for all games in part~(ii).
Consider two donors who can give to the projects $\{1, 2\}$ and $\{2, 3\}$, respectively, and suppose that $d_{ij}$ is one for the projects $1$ and $3$ and $\epsilon > 0$ for project $2$.
At equilibrium, let each donor give $1$ to the project that only she supports and $\epsilon / 2$ to project $2$.
For small $s$, we change the gifts of the first donor by $s (1, -1, 0)$ and those of the second donor by $s (0, 1, -1)$.
By \eqref{eq:gifts:level}, the changes keep this form, with $\dot s = -\epsilon s / (1 + \epsilon)$.

\section{Unstable Equilibria and Hopf Bifurcations}\label{app:hopf}

This section contains the proofs for \cref{sec:failure:hopf} and the constructions that show that the conditions in \cref{thm:ces,thm:small} cannot be relaxed.
We first collect some facts that we use in all of them.

\paragraph{Preimages of sets of measure zero.}
In all of our examples, the best responses are locally Lipschitz continuous on the relevant set of profiles.
By Gronwall's inequality, the map from the initial profile to the profile at a given time is then locally Lipschitz continuous, and it has a locally Lipschitz continuous inverse on its image.
Hence the preimages of sets of measure zero have measure zero, as we claimed at the beginning of \cref{sec:failure:hopf}.

\paragraph{The cubic coefficient.}
Suppose that the dynamics are smooth near an equilibrium.
Let $J$, $J_2$, and $J_3$ be the first three derivatives of the vector field at the equilibrium, where $J_2$ and $J_3$ are multilinear maps.
Suppose that $J$ has a simple pair of purely imaginary eigenvalues and that all its other eigenvalues have negative real parts.
Let $\lambda$ be one of the two imaginary eigenvalues, and let $q$ and $L$ be a right and a left eigenvector for $\lambda$ with $L q = 1$.
By~\cite[equation~(5.39)]{kuznetsov2004elements}, the first Lyapunov coefficient is a positive constant times
\begin{equation}\label{eq:hopf:cubic}
    \Re L \big[ J_3(q, q, \bar q)
    + J_2\big(\bar q, (2 \lambda I - J)^{-1} J_2(q, q)\big)
    + 2 J_2\big(q, (-J)^{-1} J_2(q, \bar q)\big) \big] .
\end{equation}
Both eigenvalues give the same value, since their eigenvectors are complex conjugates of each other.

\paragraph{Hyperbolic periodic orbits.}
The eigenvalues of the derivative of the return map of a periodic orbit are called its Floquet multipliers.
We call the orbit a \emph{hyperbolic} attracting periodic orbit if all of them have absolute value less than one.
Such an orbit persists under small smooth perturbations of the vector field.
The attracting periodic orbits that we obtain from the Hopf bifurcation theorem are hyperbolic.

\subsection{Proof of Theorem~\ref{thm:cycle:blotto}}\label{app:thm:cycle:blotto:proof}

\begin{proof}
We start with two players and three battlefields.
We compute the equilibrium for a family of values, show that in the example from \cref{sec:failure:blotto} it is unstable for all speeds, and find the value of the second battlefield at which it loses stability for given speeds.
We then show that the cubic coefficient is negative there, which is the longest calculation.
Next, we do the same for three players and two battlefields.
Finally, we add more battlefields and players to these examples.

In both examples, the best responses are smooth where they are positive on every battlefield.
By \cref{lem:blotto:limits}, a trajectory with positive expenditures can converge only to a Nash equilibrium.

\paragraph{Two players and three battlefields.}
Each of the two players has a budget of $1 / 2$.
Let
\[
    K = \frac{100}{21} , \qquad 1 \le h \le \frac43 , \qquad p = \frac hK , \qquad
    v_1 = \left(21, \, \frac{100 - 42 h}{11 h}, \, 1\right) ,
\]
and let $v_2$ consist of the entries of $v_1$ in reverse order.
The parameter $h$ changes only the common value of the second battlefield, and for $h = 4 / 3$ we obtain the values in \cref{sec:failure:blotto}.
We claim that the unique equilibrium is
\begin{equation}\label{eq:aneg:4}
    x_1^* = \left(\frac{21 p}{22}, \, \frac{1 - 2 p}{2}, \, \frac{p}{22}\right) , \qquad
    x_2^* = \left(\frac{p}{22}, \, \frac{1 - 2 p}{2}, \, \frac{21 p}{22}\right) ,
\end{equation}
with the totals $S = (p, 1 - 2 p, p)$.
This is an equilibrium, since substitution shows that the marginal utilities $v_{1j} x_{2j}^* / S_j^2$ of the first player are the same on all battlefields, and by symmetry so are those of the second player.

To prove uniqueness, consider any equilibrium, and let $z$ be the second player's Lagrange multiplier divided by the first player's.
By \cref{lem:blotto:limits}, all expenditures are positive.
Dividing the first-order conditions of the two players, we get $x_{1j} / x_{2j} = z v_{1j} / v_{2j}$, and then the total on battlefield $j$ is proportional to $v_{1j} v_{2j} / (v_{2j} + z v_{1j})$.
In particular, $z$ determines the equilibrium.
Since the budgets are equal,
\begin{equation}\label{eq:aneg:5}
    \sum_j \frac{v_{1j} v_{2j} (z v_{1j} - v_{2j})}{(v_{2j} + z v_{1j})^2} = 0 .
\end{equation}
If we clear denominators and divide by $z - 1$, we obtain, up to a constant factor, the polynomial $z^4 + M z^3 + N z^2 + M z + 1$ with
\[
    M = -\frac{4 (284 h - 221)}{21 (2 h + 1)} , \qquad
    N = -\frac{2 (58338 h - 98123)}{441 (2 h + 1)} .
\]
Dividing it by $z^2$ gives a monic quadratic function of $z + 1 / z$, whose minimum is
\[
    N - 2 - \frac{M^2}{4} = \frac{1936 h (400 - 289 h)}{441 (2 h + 1)^2} > 0 .
\]
Hence $z = 1$ is the only positive solution of \eqref{eq:aneg:5}.

\paragraph{Instability for all speeds.}
Since each player's expenditures sum to $1 / 2$, two of them determine her action.
Let $u$ be the vector of the deviations of the first player's expenditures on battlefields $1$ and $3$ from \eqref{eq:aneg:4}, and let $\tilde u$ be the vector of the deviations of the second player's expenditures on battlefields $3$ and $1$, in this order.
In these coordinates both players have the same best-response function $F$, and the dynamics are
\[
    \dot u = a_1 (F(\tilde u) - u) , \qquad \dot{\tilde u} = a_2 (F(u) - \tilde u) .
\]

To compute the derivative $A$ of $F$ at zero, consider the first player's best response.
By \eqref{eq:blotto:response}, it raises the total on battlefield $j$ to a multiple of $\sqrt{v_{1j} x_{2j}}$, and these totals sum to one.
Let $y$ be a small change in the second player's expenditures, whose entries sum to zero.
Then to first order, the total on battlefield $j$ after the best response changes by
\[
    S_j \left( \frac{y_j}{2 x_{2j}^*} - \sum_k S_k \frac{y_k}{2 x_{2k}^*} \right) .
\]
Since $S_j / (2 x_{2j}^*)$ is equal to $11$, $1$, and $11 / 21$ on the three battlefields, the best response itself changes by
\[
    (I - S \one^\top) \diag\left(10, 0, -\tfrac{10}{21}\right) y .
\]
With $y = (\tilde u_2, -\tilde u_1 - \tilde u_2, \tilde u_1)$, we obtain
\[
    A = \begin{pmatrix}
        \frac{10 p}{21} & 10 (1 - p) \\[2pt]
        -\frac{10 (1 - p)}{21} & -10 p
    \end{pmatrix} ,
    \qquad \mu_\pm = -h \pm \ii \sqrt D , \qquad D = K - 2 h - h^2 > 0 ,
\]
where $\mu_\pm$ are the eigenvalues of $A$.
The eigenvalues $\lambda$ of the linearization of the dynamics are the solutions of the two equations
\begin{equation}\label{eq:aneg:7}
    (\lambda + a_1)(\lambda + a_2) = a_1 a_2 \mu_\pm^2 .
\end{equation}

For $h = 4 / 3$, we have $D = 20 / 63$ and $\Re(\mu_\pm^2) = h^2 - D = 92 / 63 > 1$.
As we showed in \cref{sec:failure:blotto}, each of the two equations then has a solution with a positive real part.
Its other solution has a negative real part, since the two solutions sum to $-(a_1 + a_2)$.
Hence no eigenvalue has real part zero, and the first claim of the theorem follows from the argument at the beginning of \cref{sec:failure:hopf}.

\paragraph{The loss of stability for given speeds.}
We now fix the speeds and vary $h$.
By symmetry and by a change of the unit of time, we can assume that $a_1 \ge a_2$ and $a_1 + a_2 = 2$.
Let $\sigma = a_1 a_2$, and let
\[
    \Delta(h) = h^2 - D + \sigma h^2 D - 1 , \qquad
    h_0 = \frac{\sqrt{3 + 2 K} - 1}{2} < \frac97 .
\]
The solutions of \eqref{eq:aneg:7} are $-1 \pm \sqrt{1 + \sigma (\mu_\pm^2 - 1)}$.
Let $\rho + \ii \iota$ be the square root of $1 + \sigma (\mu_+^2 - 1)$ with $\rho > 0$.
Comparing the real and imaginary parts of its square, we see that
\[
    \sigma \Delta(h) = (\rho^2 - 1)(1 + \iota^2) .
\]
Thus the largest real part of an eigenvalue, which is $\rho - 1$, has the same sign as $\Delta(h)$, and where $\Delta$ crosses zero with a positive derivative, so does $\rho - 1$.

We show that $\Delta$ has exactly one zero.
Let us first consider the interval $[1, h_0]$.
We have $\Delta(1) = -(1 - \sigma) D \le 0$, and $\Delta(h_0) > 0$, since $h^2 - D = 1$ at $h = h_0$.
The derivative of $\Delta$ is affine in $\sigma \in (0, 1]$.
For $\sigma = 0$, it is $4 h + 2$.
For $\sigma = 1$, we have $\Delta = (h^2 - 1)(1 + D)$, whose derivative $2 h (1 + D) - 2 (h^2 - 1)(1 + h)$ is positive, since $h \le 9 / 7$ and $D \ge K - 18 / 7 - 81 / 49 > 1 / 2$.
Hence $\Delta$ is strictly increasing on $[1, h_0]$.
For $h \ge h_0$, we have $h^2 - D \ge 1$ and therefore $\Delta(h) > 0$.
Thus $\Delta$ has a unique zero $h_c \in [1, h_0)$.

At $h = h_c$, there is a simple pair of nonzero imaginary eigenvalues, and the other two eigenvalues have real part $-2$.
We show below that the cubic coefficient is negative at $h_c$.
Hence for every $h$ slightly larger than $h_c$, there is a hyperbolic attracting periodic orbit close to the equilibrium.
Near the equilibrium, all expenditures and all best responses are positive, so the dynamics are smooth there.
This proves the second claim of the theorem.

The value $h_c$ depends on the speeds.
It is equal to one if the speeds are equal, and it tends to $h_0$ as $\sigma$ tends to zero.
Hence for a fixed $h$ slightly larger than one, there is an attracting periodic orbit if the speeds are equal, but the equilibrium is locally attracting if the speeds are sufficiently different.

\paragraph{Rates of convergence near the equilibrium.}
For $1 \le h < h_c$, the four eigenvalues are simple and have negative real parts, so the distance to the equilibrium decays with the exponent $1 - \rho$ in the rescaled time, and this exponent cannot be improved (see \cref{lem:rates:linear}).
The derivative of $b(x) - x$ at the equilibrium is invertible, and each player's utility has a negative definite Hessian on the changes in her expenditures that sum to zero.
By \cref{lem:rates:gains}, the exponent for the Nash gap is therefore $2 (1 - \rho)$.

For $h = h_c$, the equilibrium is still locally attracting, since the cubic coefficient is negative.
On the center manifold, the distance $r$ to the equilibrium in suitable coordinates satisfies $\dot r = -c r^3 + O(r^4)$ for some $c > 0$, so $r$ is of order $t^{-1/2}$ unless it is zero.
Every other trajectory near the equilibrium approaches a trajectory on the center manifold exponentially fast.
Hence the distance to the equilibrium is $O(t^{-1/2})$ and the Nash gap is $O(t^{-1})$, and neither order can be improved.

\paragraph{The sign of the cubic coefficient.}
We evaluate \eqref{eq:hopf:cubic} at $h = h_c$ for all speeds at once.
Since $\Delta(h_c) = 0$, we can express $\sigma$ in terms of $h$.
Let
\[
    j = \ii \sqrt D , \quad \mu = -h + j , \quad
    \sigma = \frac{1 + D - h^2}{D h^2} , \quad
    \kappa^2 = 1 - \sigma , \quad a_1 = 1 + \kappa , \quad a_2 = 1 - \kappa , \quad
    \lambda = -\sigma h j .
\]
Then $\lambda$ is the imaginary eigenvalue with a negative imaginary part.
Let
\[
    q_0 = \begin{pmatrix} 1 \\ (\mu - A_{11}) / A_{12} \end{pmatrix} , \qquad
    \gamma = \frac{1 + \lambda / a_1}{\mu} , \qquad
    q = \begin{pmatrix} q_0 \\ \gamma q_0 \end{pmatrix} ,
\]
\[
    l(z) = \frac{(A_{11} - \bar \mu) z_1 + A_{12} z_2}{2 j} , \qquad
    L(u, \tilde u) = \frac{(a_2 + \lambda) \, l(u) + a_1 \mu \, l(\tilde u)}{2 (1 + \lambda)} .
\]
Here $q_0$ and $l$ are a right and a left eigenvector of $A$ for $\mu$ with $l(q_0) = 1$.
It follows that $q$ and $L$ are a right and a left eigenvector of the linearization $J$ of the dynamics for $\lambda$, and that $L q = 1$.
Let $R(h)$ be the number in \eqref{eq:hopf:cubic} divided by the positive number $\sigma (1 + |\gamma|^2)$.
With this normalization, $\kappa$ cancels, and $R$ is a rational function of $h$.

To compute it, we need the derivatives of $F$ up to order three.
For $z \in \R^2$, let $e_1(z), e_2(z), e_3(z)$ be the entries of the vector $(z_2, -z_1 - z_2, z_1)$ divided by $2 x_{21}^*$, $2 x_{22}^*$, and $2 x_{23}^*$, respectively.
If the second player deviates by $z$, the total on battlefield $j$ after the first player's best response is
\[
    T_j(z) = \frac{N_j(z)}{\sum_k N_k(z)} , \qquad
    N_j(z) = S_j \sqrt{1 + 2 e_j(z)} .
\]
The first three derivatives of $N_j$ at zero are the multilinear maps
\[
    S_j e_j(z) , \qquad -S_j e_j(z) e_j(z') , \qquad 3 S_j e_j(z) e_j(z') e_j(z'') .
\]
Differentiating the equation $T_j \sum_k N_k = N_j$ repeatedly, we obtain the derivatives of $T$ from them.
Since $F$ consists of the first and third components of $T$ up to affine functions, the higher derivatives of $F$ are the corresponding components of those of $T$.
The two linear systems in \eqref{eq:hopf:cubic} have the matrices $2 \lambda I - J$ and $-J$.
If we divide each row by the speed of the corresponding player, the diagonal blocks become $(1 + 2 \lambda / a_i) I$ and $I$, respectively, and the off-diagonal blocks become $-A$.
Thus each system reduces to a system of two equations.

The result is
\[
    R(h) = \frac{-55000 P(h)}{583443 \, h (21 h - 100)(21 h - 50) Q_1(h) Q_2(h)} ,
\]
where the coefficients of $P$, $Q_1$, and $Q_2$ are as follows.
\begin{center}\small
\begin{tabular}{rrrr}\toprule
Degree & $P$ & $Q_1$ & $Q_2$\\\midrule
0 & 2120009333090000 & 14641 & 43923 \\
1 & -5601125989465600 & -10164 & -30492 \\
2 & 4075174324204599 & -6300 & -22400 \\
3 & 1350844963488636 & 2646 & 9408 \\
4 & -2546819470492920 & 1323 & 4704 \\
5 & 105676293519090 & & \\
6 & 619731501076233 & & \\
7 & -27585044180190 & & \\
8 & -69393282151536 & & \\
9 & -10150447258728 & & \\
10 & 373646232288 & & \\
11 & 1553395983552 & & \\
12 & 461078666496 & & \\
\bottomrule\end{tabular}
\end{center}
The substitution $h = (1 + 9 t / 7) / (1 + t)$ maps $t \ge 0$ onto $[1, 9 / 7)$, which contains $h_c$.
If we substitute it in one of these polynomials of degree $d$ and multiply by $(1 + t)^d$, all coefficients of the resulting polynomial in $t$ are positive.
Thus $P$, $Q_1$, and $Q_2$ are positive on this interval, and since both linear factors in the denominator are negative, $R(h) < 0$.
The program \texttt{blotto\_hopf.py} carries out the whole calculation in exact arithmetic, using only $j^2 = -D$ and $\kappa^2 = 1 - \sigma$, and checks the signs of the coefficients.

\paragraph{Three players and two battlefields.}
We now consider three players with total budget one.
Let $r = 1 / 14$, and let
\[
    B_1 = B_2 = \frac{1 - r}{2} , \quad B_3 = r , \qquad
    v_1 = (w, 1) , \quad v_2 = (1, w) , \quad v_3 = (1, 1) , \qquad 6 \le w \le 11 .
\]
Thus the budgets are proportional to $(13, 13, 2)$.
We number the players such that the third player has the lowest speed.

Let $x_i$ be player $i$'s expenditure on the first battlefield, let $s_i$ be the total expenditure of her opponents on it, let $m_i = 1 - B_i$ be the total budget of her opponents, and let $w_i$ be her value for the first battlefield divided by her value for the second one.
If player $i$'s best response is positive on both battlefields, her marginal utilities there are equal.
Hence the best response raises the total on the first battlefield to $T_i(s_i)$, where
\[
    T_i(s_i) = \frac{\sqrt{w_i s_i}}{\sqrt{w_i s_i} + \sqrt{m_i - s_i}} , \qquad
    b_i(s_i) = \big[T_i(s_i) - s_i\big]_{[0, B_i]} .
\]
Here $[\, \cdot \,]_{[0, B_i]}$ denotes the projection onto the interval $[0, B_i]$.
The formula for $b_i$ holds for all $0 < s_i < m_i$, i.e., whenever her opponents spend on both battlefields, since her utility is then strictly concave in her expenditure on the first one.

\paragraph{The unique equilibrium.}
Consider an equilibrium with the total $T \in (0, 1)$ on the first battlefield, and let $z = T / (1 - T)$.
Given $T$, the difference between player $i$'s marginal utilities on the two battlefields is strictly decreasing in $x_i$, so she must spend
\[
    x_i(T) = \left[T - \frac{m_i z^2}{z^2 + w_i}\right]_{[0, B_i]} .
\]
For $T = 1 / 2$, all three amounts are between their bounds, the first two sum to $B_1$, and $x_3(T) = r / 2$.
Hence they sum to $1 / 2$, and we have an equilibrium.

There is no other one.
By symmetry, it suffices to show that $\sum_i x_i(T) > T$ if $T < 1 / 2$, i.e., if $z < 1$.
Let $m = m_1 = m_2 = 15 / 28$.
The derivative of $m z^2 / (z^2 + w)$ with respect to $T$ is at most $8 m / w < 1$, so the expression in brackets for the first player is increasing in $T$.
At $T = 1 / 2$, it is less than $B_1$, and the expression for the second player is smaller.
Thus the upper bound $B_i$ does not bind for the first two players, and their expenditures are at least as large as the expressions in brackets.

Suppose first that $x_3(T) = r$.
Then $(1 - r) z^2 / (1 + z^2) \le T - r < 1 / 2 - r$, so $z^2 < 6 / 7$.
It follows that $m z^2 / (z^2 + w) < m / 8 < r$, so the first and the third player together spend more than $T$.
Suppose now that $x_3(T) < r$.
Then $x_3(T) \ge T - (1 - r) z^2 / (z^2 + 1)$.
The sum of $z^2 / (z^2 + w_i)$ over the first two players is increasing in $w$, since $z < 1$, so it is largest for $w = 11$.
Therefore
\[
    \sum_i x_i(T) - T \ge 2 T
    - m \left[\frac{z^2}{z^2 + 11} + \frac{11 z^2}{11 z^2 + 1}\right]
    - (1 - r) \frac{z^2}{z^2 + 1} .
\]
The right side has the same sign as $z (1 - z)(154 z^4 - 375 z^3 + 958 z^2 - 375 z + 154)$.
The last factor is $z^2 (154 y^2 - 375 y + 650)$ with $y = z + 1 / z$, and the quadratic polynomial in $y$ has no real roots.
Hence the right side is positive.

At the equilibrium, the best responses have the slopes
\[
    k_1 = k_2 = k := \frac{(1 + w)^2}{4 w (1 + r)} - 1 , \qquad
    k_3 = l := \frac{1}{2 (1 - r)} - 1 = -\frac{6}{13} .
\]
As $w$ increases from $6$ to $11$, the slope $k$ increases strictly from $163 / 180 < 1$ to $113 / 55 > 2$.

\paragraph{The loss of stability with three players.}
We now fix the speeds and vary $w$.
By a change of the unit of time, we can assume that $a_1 + a_2 = 1$.
Let $\sigma = a_1 a_2$ and $\tau = a_3$.
Since the third player has the lowest speed, $0 < \tau \le 1 / 2$ and $\sigma \ge \tau (1 - \tau)$.
The characteristic polynomial of the linearization is $\lambda^3 + (1 + \tau) \lambda^2 + \beta_1 \lambda + \beta_0$ with
\[
    \beta_1 = \sigma (1 - k^2) + \tau (1 - k l) , \qquad
    \beta_0 = \sigma \tau (1 + k)\big[1 - k (1 + 2 l)\big] .
\]
We have $\beta_0 > 0$, since $1 + 2 l = 1 / 13$ and $k < 13$.
By the Routh--Hurwitz criterion, all roots have negative real parts if and only if
\begin{equation}\label{eq:aneg:12}
    (1 + \tau) \beta_1 - \beta_0
    = \sigma (1 - k^2) + \tau (1 + \tau)(1 - k l) + 2 \sigma \tau k l (1 + k)
\end{equation}
is positive.
This is a strictly concave quadratic function of $k$ that is positive at $k = 0$, so it has a unique positive zero $k_c$.

We claim that $1 < k_c \le 2$, and that $k_c < 19 / 10$ if $\tau \le 1 / 4$.
At $k = 1$, the expression is positive, since $\sigma \le 1 / 4$.
At $k = 2$ and $k = 19 / 10$, it is decreasing in $\sigma$, so we obtain an upper bound if we replace $\sigma$ by $\tau (1 - \tau)$.
Divided by $\tau$, this bound is a convex quadratic function of $\tau$.
For $k = 2$, it is equal to $-3 (1 - \tau) + (1 + \tau)(1 - 2 l) + 12 \tau (1 - \tau) l$, which is nonpositive at $\tau = 0$ and $\tau = 1 / 2$.
For $k = 19 / 10$, it is negative at $\tau = 0$ and $\tau = 1 / 4$.
This proves the claim.

At $k = k_c$, the characteristic polynomial is equal to $(\lambda + 1 + \tau)(\lambda^2 + \beta_0 / (1 + \tau))$, so there is a simple pair of imaginary eigenvalues.
If $u \pm \ii v$ is this pair for $k$ close to $k_c$, then \eqref{eq:aneg:12} is equal to $-2 u [(1 + \tau + u)^2 + v^2]$.
Since \eqref{eq:aneg:12} has a negative derivative at $k_c$ and $k$ increases strictly in $w$, the pair crosses the imaginary axis with a positive derivative as $w$ increases.
For larger $k$, no eigenvalue has real part zero.
In particular, for $w = 11$ and all such speeds, the trajectories from almost every initial profile with positive expenditures do not converge.

\paragraph{The sign of the cubic coefficient with three players.}
We evaluate \eqref{eq:hopf:cubic} at $k = k_c$.
We use $k$ and $\tau$ as parameters, since \eqref{eq:aneg:12} then determines
\[
    \sigma = \frac{\tau (1 + \tau)(1 - k l)}{(1 + k)\big(k (1 - 2 \tau l) - 1\big)} , \qquad
    a_1, a_2 = \frac{1 \pm \sqrt{1 - 4 \sigma}}{2} , \qquad
    j^2 = -\frac{\beta_0}{1 + \tau} ,
\]
where $j$ is one of the imaginary eigenvalues.
Let $k_i u + \alpha_i u^2 + \delta_i u^3 + O(u^4)$ be the expansion of the change in player $i$'s best response, where $u$ is the deviation of $s_i$ from its value at the equilibrium.
Inverting $s_i = m_i T^2 / (T^2 + w_i (1 - T)^2)$ at $T = 1 / 2$, we obtain
\[
    \begin{split}
        & \alpha_1 = -\alpha_2 , \qquad
        \alpha_1^2 = 16 (k + 1)^3 \left(k + 1 - \frac{1}{1 + r}\right) , \qquad \alpha_3 = 0 , \\
        & \delta_1 = \delta_2 = 4 (k + 1)^2 \left(5 (k + 1) - \frac{4}{1 + r}\right) , \qquad
        \delta_3 = \frac{1}{2 (1 - r)^3} .
    \end{split}
\]

For $d \in \{0, 1, 2\}$, let $E_{di} = 1 / (1 + k_i + d j / a_i)$.
We normalize the right eigenvector for $j$ such that its entries sum to one.
Then its entries are $k_i E_{1i}$, so $s_i$ changes by $u_i = 1 - k_i E_{1i}$.
The entries of the left eigenvector are proportional to $E_{1i} / a_i$.
To solve the two linear systems in \eqref{eq:hopf:cubic}, we express each player's change by the change $W_d$ in the total.
Let $X_{2i} = 2 \alpha_i u_i^2$ and $X_{0i} = 2 \alpha_i |u_i|^2$.
Then for $d = 2$ and $d = 0$, the changes in the total and in $s_i$ are
\[
    W_d = \frac{\sum_i E_{di} X_{di}}{1 - \sum_i k_i E_{di}} , \qquad
    H_{di} = (1 - k_i E_{di}) W_d - E_{di} X_{di} .
\]
Hence the cubic coefficient has the sign of
\begin{equation}\label{eq:aneg:13}
    \Re \frac{\sum_i E_{1i} \big[6 \delta_i u_i^2 \bar u_i
    + 2 \alpha_i (\bar u_i H_{2i} + 2 u_i H_{0i})\big]}
    {\sum_i k_i E_{1i}^2 / a_i} .
\end{equation}

Since $\alpha_1 = -\alpha_2$ and $\alpha_3 = 0$, this number depends on $\alpha_1$ only through $\alpha_1^2$, and it does not change if we exchange $a_1$ and $a_2$.
Thus it is a rational function $N / M$ of $k$ and $\tau$.
We choose the signs such that $M$ is positive at $(k, \tau) = (2, 1)$.
Up to a common positive factor, the coefficients of $k^i \tau^j$ in $N$ and $M$ are as follows, where blank entries are zero.
\begin{center}\scriptsize
\setlength{\tabcolsep}{1.6pt}
\begin{tabular}{@{}lrrrrrrrr@{}}\toprule
& $\tau^0$ & $\tau^1$ & $\tau^2$ & $\tau^3$ & $\tau^4$ & $\tau^5$ & $\tau^6$ & $\tau^7$ \\\midrule
$N$, $k^0$ &  & $-582187424$ & $-3500225248$ & $-4590640288$ & $1996844512$ & $3669446976$ &  &  \\
$N$, $k^1$ &  & $91395200$ & $-7885085728$ & $-17361415968$ & $5062564000$ & $12014548000$ & $-2432951040$ &  \\
$N$, $k^2$ &  & $7517817632$ & $28807556128$ & $23725842400$ & $11488721504$ & $-8130026112$ & $-18589908480$ & $-1407264768$ \\
$N$, $k^3$ &  & $-1018962516$ & $4269371964$ & $-24089490516$ & $-70654905516$ & $-87058296408$ & $-54878085264$ & $-9096869376$ \\
$N$, $k^4$ &  & $-8214305164$ & $-28927736292$ & $-53511366532$ & $-65531360076$ & $-66125300368$ & $-43501692336$ & $-10109816640$ \\
$N$, $k^5$ &  & $791787308$ & $-1872036452$ & $587627644$ & $13005137540$ & $9896322168$ & $-2347277184$ & $-2489913216$ \\
$N$, $k^6$ &  & $1486428684$ & $2191876596$ & $2143980612$ & $6208240812$ & $7784442576$ & $3178756224$ & $164021760$ \\
$N$, $k^7$ &  & $-71973720$ & $-925850952$ & $-2626353288$ & $-2954374488$ & $-1386303552$ & $-204405120$ &  \\
$N$, $k^8$ &  &  & $75928320$ & $220484160$ & $213295680$ & $68739840$ &  &  \\
\midrule
$M$, $k^0$ & $111387900$ & $445551600$ & $111387900$ & $-668327400$ &  &  &  &  \\
$M$, $k^1$ & $-116957295$ & $-631483710$ & $-1542722415$ & $-1518302760$ & $416419380$ & $308458800$ &  &  \\
$M$, $k^2$ & $-105818505$ & $-496961400$ & $-324837435$ & $1194355110$ & $2453236110$ & $1327954680$ & $211175640$ &  \\
$M$, $k^3$ & $116957295$ & $715453050$ & $2045286165$ & $3262869480$ & $2983913010$ & $1527023160$ & $385299720$ & $35773920$ \\
$M$, $k^4$ & $-5569395$ & $-32559540$ & $-109773105$ & $-198596970$ & $-194602590$ & $-82288440$ & $-11625120$ &  \\
$M$, $k^5$ &  &  & $988650$ & $2889900$ & $3955770$ & $1124280$ &  &  \\
$M$, $k^6$ &  &  &  &  & $-28080$ &  &  &  \\
\bottomrule\end{tabular}
\end{center}
Let $f$ be one of the polynomials $-N$ and $M$, and let $d$ be its degree in $k$.
To show that $f$ is positive on the relevant range, we expand
\[
    (1 + \zeta)^d f\left(\frac{1 + \bar k \zeta}{1 + \zeta}, \, \tau_0 + \xi\right)
\]
as a polynomial in $\zeta$ and $\xi$ for $(\bar k, \tau_0) = (19 / 10, 0)$ and $(\bar k, \tau_0) = (2, 1 / 4)$.
In all four cases, every nonzero coefficient is positive.
Any computer algebra system can check this, and so does the program \texttt{blotto\_hopf.py}.
The numbers $\zeta \ge 0$ correspond to $1 \le k < \bar k$.
Hence $f(k_c, \tau) > 0$ for $\tau \le 1 / 4$ by the first expansion, and for $\tau \ge 1 / 4$ and $k_c < 2$ by the second one.
If $k_c = 2$, we use the coefficient of $\zeta^d$ in the second expansion, which is $f(2, 1 / 4 + \xi)$ and has a positive constant term.
Thus \eqref{eq:aneg:13} is negative for all speeds.
Hence for $w$ slightly above the value at which $k = k_c$, there is a hyperbolic attracting periodic orbit along which all expenditures are positive.

\paragraph{More battlefields.}
We replace one battlefield in the example with two players by several battlefields and divide both players' values for it among them in the same positive proportions.
If both players divide their expenditures in these proportions, then by \eqref{eq:blotto:response} so do their best responses, and the dynamics on these profiles are those of the original game.
Equation~\eqref{eq:aneg:5} does not change either, so the equilibrium remains unique.

It remains to consider changes in the expenditures on the new battlefields that sum to zero for each player.
To first order, they do not change the multipliers in \eqref{eq:blotto:response}, since the value divided by the opponent's expenditure is the same on all new battlefields.
At the equilibrium, they therefore follow a linear system with two variables for each new battlefield, in which the slopes of the two best responses have the product $-(x_{1j}^* - x_{2j}^*)^2 / (4 x_{1j}^* x_{2j}^*) \le 0$, where $j$ is the original battlefield.
Its eigenvalues have negative real parts for all speeds.
Thus for the values in \cref{sec:failure:blotto}, the trajectories from almost every initial profile with positive expenditures still do not converge.
Moreover, by continuity, the additional Floquet multipliers of a periodic orbit close to the equilibrium have absolute value less than one, so attracting periodic orbits that are sufficiently close to the equilibrium remain attracting.

\paragraph{Limits of equilibria.}
Before we add players, we show that small changes in one of these examples do not create other equilibria.
Consider a sequence of games with the players of the example and possibly some additional players.
Suppose that the values and budgets of the original players converge to those in the example and that the budgets of the additional players tend to zero.
Choose an equilibrium of each game, and pass to a subsequence along which the original players' expenditures and winning probabilities converge.
We claim that the limit of the expenditures is the equilibrium of the example.

Consider an original player, and suppose that she mixes her limiting expenditures with an allocation of her budget that is positive on every battlefield.
For any fixed weight of the second allocation, this does not increase her utility in the limit.
Now let this weight tend to zero.
On the battlefields on which other players spend a positive amount in the limit, her winning probability tends to its limiting value, and on all other battlefields it tends to one.
Therefore her limiting winning probability must already be one on every battlefield on which nobody else spends in the limit.
This excludes battlefields on which no original player spends in the limit, since the condition would hold for all of them.
It also excludes battlefields on which only one of them spends in the limit, since this player could move part of her expenditure to a battlefield on which others spend.
Hence in the limit, at least two players spend on every battlefield, so the utilities are continuous there, and the limit is an equilibrium of the example.

At the equilibrium of the example, the linearization of the dynamics has no eigenvalue zero.
By the implicit function theorem, the example therefore still has a unique equilibrium after small changes in the values and budgets, and the hyperbolic attracting periodic orbit persists.
The same holds if every player has to spend at least a small positive amount on each battlefield, since these constraints do not bind near the equilibrium and the orbit.

\paragraph{More players.}
Finally, we add players to an example with $n_0 \in \{2, 3\}$ original players and a hyperbolic attracting periodic orbit for their prescribed speeds.
For each new player, we choose one battlefield and give her a small budget $\epsilon > 0$ and a large value for this battlefield.
Since the original players spend positive amounts on every battlefield, we can choose this value such that near the orbit and near the equilibrium, her marginal utility on her battlefield is larger than on all others even if she spends her whole budget on it.
A single value works for all small $\epsilon$.
There, her best response is to spend her whole budget on this battlefield.

We describe the expenditures of the new players as fractions of their budgets.
As $\epsilon$ tends to zero, their influence on the original players vanishes, and the dynamics near the orbit tend to those of the original game together with independent exponential adjustments of the new players toward their best responses.
Hence for small $\epsilon$, there is still a hyperbolic attracting periodic orbit.
The original players spend positive amounts on every battlefield along this orbit, and its basin of attraction is open, so it contains profiles in which all expenditures are positive.
By the argument on limits of equilibria above, all equilibria are close to the equilibrium of the original game if $\epsilon$ is small.
There, the best responses of the new players do not change, and the implicit function theorem shows that the equilibrium is unique.

This proves the last claim of the theorem.
For $m = 2$, we start from the example with three players and give the role of the third player to a player with the lowest speed among the first three.
For $m \ge 3$, we start from the example with two players and three battlefields and add battlefields as above.
In both cases, we then add players if necessary.
\end{proof}

\subsection{Sharpness of the Budget Bound in Theorem~\ref{thm:small}}\label{app:blotto:small}

\begin{proof}
We prove the second part of \cref{thm:small}.
Fix $m \ge 3$ and $\Lambda \ge 80$.
We start with one of the two examples in \cref{app:thm:cycle:blotto:proof} and add battlefields together with many players, each of whom values one of the new battlefields highly.
We show that at every equilibrium, the new players spend only on the new battlefields and the original players only on the original ones.
Hence the enlarged game has a unique equilibrium, and the periodic orbit of the original game gives an attracting periodic orbit of the enlarged game.

\paragraph{The enlarged game.}
We scale the budgets such that the largest one is equal to one.
This is no restriction, since multiplying all budgets and expenditures by the same constant does not change the winning probabilities.

For $m = 3$, we start with two battlefields and three players, who have the budgets $1$, $1$, and $2 / 13$ and the values $(w, 1)$, $(1, w)$, and $(1, 1)$, where $6 \le w \le 11$.
For $m \ge 4$, we start with three battlefields and two players, who have the budget one and the values $(21, v, 1)$ and $(1, v, 21)$, where $3 \le v \le 58 / 11$.
We then add battlefields until there are $m$ of them.
For each new battlefield, we add $D = \lfloor \Lambda / 16 \rfloor$ players with budget one, who value this battlefield at $\Lambda$ and every other battlefield at one.
We call it their favorite battlefield.
The original players value every new battlefield at one.

Thus the largest ratio between a player's values for two battlefields is $\Lambda$.
There are at least $m / 4$ new battlefields, and $D \ge \Lambda / 20$, so the total budget is at least $m \Lambda / 80$.
Hence no player has more than a fraction $80 / (m \Lambda)$ of it.
For $m \ge 4$, all budgets are equal.

\paragraph{Expenditures at equilibrium.}
We show that at every equilibrium, each new player spends her whole budget on her favorite battlefield, and the original players spend only on the original battlefields.
By \cref{lem:blotto:limits}, an equilibrium exists, and at every equilibrium at least two players spend positive amounts on each battlefield.
Let $S_j$ be the total expenditure on battlefield $j$, and let $\lambda_i$ be player $i$'s Lagrange multiplier.
The first-order conditions give
\begin{equation}\label{eq:small:shares}
    p_{ij} = \left[1 - \frac{\lambda_i S_j}{v_{ij}}\right]_+ .
\end{equation}
In particular, player $i$ spends on battlefield $j$ if and only if $v_{ij} / S_j > \lambda_i$.
For given totals, the sum of her expenditures is strictly decreasing in $\lambda_i$ as long as it is positive.
Hence players with the same values and budgets spend the same amounts.

We first bound the totals on the new battlefields.
Consider a new battlefield $j$ and one of the $D$ players whose favorite battlefield it is.
Since these players spend the same amounts, she wins it with probability at most $1 / D$.
By \eqref{eq:small:shares},
\[
    \lambda_i \ge \frac{\Lambda (1 - 1 / D)}{S_j} > \frac{1}{S_j} .
\]
Hence she can spend on another battlefield $k$ only if $S_k < S_j$.
It follows that on a new battlefield with the largest total among the new ones, only its own $D$ players and the original players can spend.
Since the budgets of the original players sum to less than three, $S_j \le D + 3$ for every new battlefield.
Since $D \ge 5$ and $\Lambda \ge 16 D$, every new player therefore has
\[
    \lambda_i \ge \frac{\Lambda (1 - 1 / D)}{D + 3} \ge \frac{16 (D - 1)}{D + 3} \ge 8 ,
\]
and she can spend on a battlefield other than her favorite one only if its total is less than $1 / 8$.
Now consider a new battlefield with the smallest total among the new ones.
Its $D$ players spend nothing on the other new battlefields, and together they spend less than $3 / 8$ on the original battlefields, of which there are at most three.
Hence the total on every new battlefield is at least $D - 3 / 8 > 1$.

Next, we show that the total on every original battlefield is larger than $1 / 8$.
Consider the first two original players, whose budgets are equal to one.
If one of them spends on a new battlefield, her multiplier is less than one, since she values this battlefield at one and its total is larger than one.
Otherwise, we multiply her marginal utilities on the original battlefields by her expenditures and add them, which gives
\[
    \lambda_i = \sum_j v_{ij} p_{ij} (1 - p_{ij}) \le \frac14 \sum_j v_{ij} .
\]
Hence both multipliers are at most three if there are two original battlefields, and at most seven if there are three.
By \eqref{eq:small:shares}, on each original battlefield $j$,
\[
    1 \ge p_{1j} + p_{2j} \ge 2 - S_j \left(\frac{\lambda_1}{v_{1j}} + \frac{\lambda_2}{v_{2j}}\right) .
\]
The sum in parentheses is at most six if there are two original battlefields.
If there are three, it is at most $7 (1 + 1 / 21)$ on the first and the third one and at most $14 / 3$ on the second one.
In all cases it is less than eight, so $S_j > 1 / 8$.

We have shown that the total on every battlefield is larger than $1 / 8$.
Thus every new player spends her whole budget on her favorite battlefield, and the total on every new battlefield is at least $D$.
It remains to show that the original players do not spend on the new battlefields.
Since they value these battlefields at one, it suffices to show that $\lambda_i > 1 / D$ for every original player $i$.
Suppose that $\lambda_i \le 1 / D$ for one of them.
Only the original players spend on the original battlefields, so the totals there are at most $28 / 13 < D / 2$.
By \eqref{eq:small:shares}, player $i$ wins each of these battlefields with a probability larger than $1 / 2$.
The same would be true for any other original player with a multiplier of at most $1 / D$, so there is no such player.
Hence all other original players spend their whole budgets on the original battlefields, and one of these budgets is equal to one.
Since player $i$ spends more than all of them together, her budget is larger than one, a contradiction.

Therefore the original players play the original game among themselves.
By \cref{app:thm:cycle:blotto:proof}, this game has a unique equilibrium, and all of its players spend positive amounts on every original battlefield.
Hence the enlarged game has a unique equilibrium as well.
Moreover, wherever a player spends nothing at the equilibrium, her marginal utility is strictly less than her multiplier.

\paragraph{The attracting periodic orbit.}
Fix positive speeds for all players.
For $m = 3$, we give the smallest budget to a player with the lowest speed among the original players.
As in \cref{app:thm:cycle:blotto:proof}, we vary $w$ if $m = 3$, and we vary $h$ in $v = (100 - 42 h) / (11 h)$ if $m \ge 4$.
Consider the parameter at which the equilibrium of the original game loses its stability.
By the strict inequalities above, for all parameters close to it and all profiles close to the equilibrium of the enlarged game, each player's best response is positive on the same battlefields as at the equilibrium.
On these battlefields, it is given by \eqref{eq:blotto:response} without the truncation at zero, and the budget constraint determines $c_i$ as a smooth function of the profile.
Hence the dynamics are smooth there.

By \cref{app:thm:cycle:blotto:proof}, for parameters slightly beyond this value, the original game has a hyperbolic attracting periodic orbit as close to its equilibrium as we wish.
Along this orbit, let the new players spend their whole budgets on their favorite battlefields, and let the original players spend nothing on the new battlefields.
This gives a periodic orbit of the enlarged game, since the best responses of the original players on the original battlefields do not change.

To show that it attracts all nearby profiles, consider the expenditures that are zero along the orbit.
Near the orbit, the corresponding best responses are also zero, so each of these expenditures satisfies $\dot x_{ij} = -a_i x_{ij}$.
Hence the linearization along the orbit is block triangular.
If $T$ is the period, the additional Floquet multipliers are the numbers $e^{-a_i T} < 1$, and the others are those of the orbit of the original game.
The formulas for the best responses also define a smooth extension of the dynamics to profiles with slightly negative expenditures, so it does not matter that the orbit lies on the boundary of the set of profiles.
Thus the orbit attracts all nearby profiles, including those in which all expenditures are positive.
\end{proof}

\subsection{Sharpness of the Interval for CES Preferences}\label{app:ces}

We now prove the last statement of \cref{thm:ces}.
All buyers have speed one.
For $\alpha = 0$, the statement follows from \cref{thm:cycle:blotto}.
We construct separate examples for $0 < \alpha < 1$ and for $\alpha > 2$, as outlined in \cref{sec:failure:markets}.
In both cases, we first study a market in which every buyer values only two goods.
At the end, we give her small positive values for the other goods.

If a buyer with value $v$ for a good bids $b$ on it and receives the share $p$, her marginal utility in \eqref{eq:abudget:N1} is equal to
\begin{equation}\label{eq:aces:marginal}
    \frac{v p^{1 - \alpha} (1 - p)}{b} .
\end{equation}
Given a profile of positive bids, we can therefore choose the values such that every marginal utility is equal to one.
The profile is then an equilibrium.

\subsubsection{Fairness Parameters below One}\label{app:ces:lower}

\begin{proof}
Let $\nu = 1 - \alpha \in (0, 1)$ and $h = 1 + \nu$.
We choose the parameters of the market in the following order.
We first choose a large odd number $n$ of buyers and goods, then the small values $\epsilon^{1 - \nu}$ for the goods that a buyer does not value at first, and finally a parameter $e$, which determines the other values.

\paragraph{The ring.}
Let $n \ge 3$ be odd with $\cos(\pi / n) > 1 - \nu$.
There are $n$ goods and $n$ buyers with budget one, and we take indices modulo $n$.
Buyer $i$ values only her primary good $i$ and her secondary good $i + 1$.
Fix $0 < e < 1 / 2$, and consider the profile at which every buyer bids $1 - e$ on her primary good and $e$ on her secondary good.
We call it the reference profile, and we choose the values such that all marginal utilities are equal to one there.

\paragraph{The linearization.}
Let $y_i$ be buyer $i$'s bid on her secondary good.
The other bid on this good is $1 - y_{i + 1}$, and the other bid on her primary good is $y_{i - 1}$.
Let
\[
    q = \frac{e}{1 - e} , \qquad A_s = h e - \nu , \qquad A_m = 1 - h e .
\]
By \eqref{eq:abudget:N1}, at the reference profile the elasticities of buyer $i$'s marginal utility on her secondary good with respect to her own bid and the other bid are $-(1 + A_s)$ and $A_s$.
On her primary good, they are $-(1 + A_m)$ and $A_m$.
If the logarithm of her bid on the secondary good changes by a small amount, the logarithm of her bid on the primary good changes by $-q$ times this amount.
We equate the changes in the logarithms of her two marginal utilities at the best response.
For the deviations $z_i$ of the bids $y_i$ from $e$, this gives the linearization
\begin{equation}\label{eq:aces:L7}
    \dot z_i = -z_i - \frac{A_m z_{i - 1} + q A_s z_{i + 1}}{1 + A_s + q (1 + A_m)} .
\end{equation}

Let
\[
    K = \frac{A_m + q A_s}{1 + A_s + q (1 + A_m)} .
\]
As $e$ increases from $0$ to $1 / 2$, $K$ decreases from $1 / (1 - \nu)$ to a number less than one, and its derivative is negative.
To see this, note that the numerator is positive, since $q < 1$ and $A_m + A_s = 1 - \nu > 0$.
For fixed $q$, increasing $e$ in $A_s$ and $A_m$ decreases the numerator and increases the denominator.
Moreover, $q$ is increasing in $e$, and the partial derivative of $K$ with respect to $q$ has the sign of $(A_s - A_m)(1 + A_s + A_m) < 0$.

The eigenvectors of the linear system \eqref{eq:aces:L7} have the entries $\exp(\ii j \theta)$, $j = 1, \ldots, n$, where $\theta$ is a multiple of $2 \pi / n$.
The real part of the eigenvalue is $-1 - K \cos \theta$, and its imaginary part is not zero for $0 < \theta < \pi$, since $A_m - q A_s > 0$.
Since $n$ is odd, $-\cos \theta \le \cos(\pi / n)$, with equality only for the two angles $\pi \pm \pi / n$.
Hence if $K \cos(\pi / n) = 1$, there is a simple pair of imaginary eigenvalues, and all other eigenvalues have negative real parts.
By our choice of $n$, this holds for exactly one $e$, which we denote by $e_n$.
As $e$ increases through $e_n$, the real part of the pair decreases through zero with a negative derivative.

\paragraph{The sign of the cubic coefficient.}
Let $f(y)$ be a buyer's optimal bid on her secondary good if both of her neighbors bid $y$ on their secondary goods.
Then $f(e) = e$, and \eqref{eq:aces:L7} shows that $f'(e) = -K$.
As $n$ tends to infinity, $e_n$ therefore tends to the unique $e \in (0, 1 / 2)$ with $f'(e) = -1$.
This equation is equivalent to
\begin{equation}\label{eq:aces:L7a}
    h (1 - 2 e)^2 = 1 .
\end{equation}
In the critical mode for large $n$, the deviations of neighboring buyers are almost opposite, as in a cycle of period two of the map $f$.
We show that \eqref{eq:hopf:cubic} is therefore close to the Schwarzian derivative
\[
    \mathcal S f(e) = \frac{f'''(e)}{f'(e)} - \frac32 \left(\frac{f''(e)}{f'(e)}\right)^2
\]
at the solution $e$ of \eqref{eq:aces:L7a}, and that $\mathcal S f(e) < 0$.

For the critical pair, we use the right eigenvector $v$ with the entries $v_j = \exp(\ii j \theta)$ and the left eigenvector $v^* / n$.
As $n$ tends to infinity, the entries of $v$ for both neighbors of buyer $j$ approach $-v_j$, and the eigenvalue $\lambda$ tends to zero.
The vector $J_2(v, \bar v)$ is a multiple of $\one$, the vector $J_2(v, v)$ is a multiple of the vector with entries $v_j^2$, and both factors tend to $f''(e)$.
On these two vectors, the matrices $-J$ and $2 \lambda I - J$, respectively, act as multiplications by numbers that tend to $1 - f'(e) = 2$.
Hence the three terms in \eqref{eq:hopf:cubic} tend to $-f'''(e)$, $-f''(e)^2 / 2$, and $-f''(e)^2$, and their sum is $\mathcal S f(e)$, since $f'(e) = -1$.
Page and Perez-Carrasco~\cite[equation~(2.15)]{page2018degradation} derive a related condition for rings in which each variable depends on only one of its neighbors.

To compute $\mathcal S f(e)$, let $t = 1 - 2 e$ and $a = e (1 - e)$.
Suppose that a buyer bids $z$ on her secondary good and both of her neighbors bid $y$ on theirs.
Up to a constant, the logarithm of her marginal utility on her secondary good divided by that on her primary good is
\[
    M(z, y) = (\nu - 1) \log \frac{z}{1 - z} - \log \frac{y}{1 - y}
    - h \log \frac{z + 1 - y}{1 - z + y} .
\]
It has the same value at all points $(f(y), y)$.
At $(e, e)$, where we evaluate all derivatives of $M$ from now on, \eqref{eq:aces:L7a} gives $M_z = M_y$, and we let $d = -M_z = -M_y = (2 - \nu) / (2 a)$.
Differentiating $M(f(y), y)$ twice and three times, we obtain
\[
    d f'' = (\partial_z - \partial_y)^2 M , \qquad
    d f''' = -(\partial_z - \partial_y)^3 M + 3 (M_{zy} - M_{zz}) f'' .
\]
Therefore
\[
    \begin{aligned}
        \mathcal S f(e)
        & = \frac{(\partial_z - \partial_y)^3 M}{d}
        + \frac{3 \big[(\partial_z - \partial_y)^2 M\big] (M_{zz} - M_{yy})}{2 d^2} \\
        & = -\frac{1 - 1 / h^2}{(2 - \nu) a^2} < 0 .
    \end{aligned}
\]
For the second equality, we use the following three derivatives.
First, $(\partial_z - \partial_y)^2 M = (2 - \nu) t / a^2$.
Second, we have $M_z - M_y = \big[h (1 - 2 z)^2 - 1\big] / \big(z (1 - z)\big)$ at every point $(z, z)$, and differentiating this along the diagonal gives $M_{zz} - M_{yy} = -4 h t / a$.
Third,
\[
    a^3 (\partial_z - \partial_y)^3 M = 2 (h - 1) \big[(1 - e)^3 + e^3\big] - 32 h a^3 .
\]
The formula follows if we substitute these derivatives and \eqref{eq:aces:L7a}, which gives $4 a = 1 - 1 / h$.
Thus for sufficiently large $n$, the cubic coefficient is negative at $e = e_n$.

\paragraph{Uniqueness on the ring.}
We show that the reference profile is the only equilibrium if $e \le 1 / 5$.
This includes $e = e_n$ for large $n$, since \eqref{eq:aces:L7a} and $h \le 2$ give $(1 - 2 e)^2 \ge 1 / 2$ and hence $e \le (1 - 1 / \sqrt 2) / 2 < 1 / 5$.

At every equilibrium, both buyers who value a good bid positive amounts on it.
If only one of them did, the marginal utility of the other one would be infinite there, and if nobody did, either of them could obtain the whole good with an arbitrarily small bid.
Thus $0 < y_i < 1$ for every $i$.

Dividing each buyer's utility by her value for her primary good, we can assume that this value is one.
Then her value for her secondary good is $b = (e / (1 - e))^{2 - \nu}$.
Let $z_i = \log(y_i / (1 - y_{i + 1}))$ be the logarithm of the ratio of the two bids on good $i + 1$, and let $z_* = \log(e / (1 - e))$ be its value at the reference profile.
With $P(z) = e^z / (1 + e^z)$, let
\[
    G_1(z) = \nu \log P(z) + \log(1 - P(z)) , \qquad
    G_2(z) = \log P(z) + \nu \log(1 - P(z)) .
\]
Equating the two marginal utilities~\eqref{eq:aces:marginal} of buyer $i$, we obtain
\[
    \log \frac{y_i}{1 - y_i} = \log b + G_1(z_i) - G_2(z_{i - 1}) .
\]

We first show that $z_i < -z_*$ for every $i$.
This is clear if $z_i < 0$.
Otherwise, the next buyer's bid $x = 1 - y_{i + 1}$ on her primary good is at most $y_i$.
Her marginal utility there is $x^{\nu - 1} y_i / (x + y_i)^{1 + \nu}$.
As a function of $y_i$, it first increases and then decreases, so on $[x, 1]$ it is at least as large as at one of the two endpoints, which gives the lower bound $2^{-1 - \nu}$.
By \eqref{eq:aces:marginal}, her marginal utility on her secondary good is at most $b \nu^\nu / \big((1 + \nu)^{1 + \nu} y_{i + 1}\big)$, since $p^\nu (1 - p)$ is maximal at $p = \nu / (1 + \nu)$.
Since $2^{1 + \nu} \nu^\nu / (1 + \nu)^{1 + \nu} \le 2$, it follows that $y_{i + 1} \le 2 b \le 1 / 2$.
Hence $z_i \le \log 2 < -z_*$.

Let $\gamma_i$ and $\eta_i$ be the slopes of the secants of $G_1$ and $G_2$, respectively, between $z_*$ and $z_i$, or the derivatives at $z_*$ if $z_i = z_*$.
Since $G_1' = \nu - (1 + \nu) P$ and $G_2' = 1 - (1 + \nu) P$, we have $|\gamma_i| < 1$ and $\eta_i < 1$.
Moreover, $\eta_i > 0$, since $G_2$ is increasing on $(-\infty, 0]$, $G_2(z) \ge G_2(-z)$ for $z \ge 0$, and $z_i < -z_*$.

Let $\Delta_i = z_i - z_*$ and $T_i = \log(y_i / (1 - y_i)) - z_*$ be the differences from the reference profile.
They satisfy
\[
    T_i = \gamma_i \Delta_i - \eta_{i - 1} \Delta_{i - 1} , \qquad
    \Delta_i = (1 - \tau_i) T_i + \tau_{i + 1} T_{i + 1} ,
\]
where $\tau_i \in [0, 1]$ is the slope of the secant of $T \mapsto \log(1 - e + e \exp T)$ between $0$ and $T_i$.
Substituting the first equation into the second one gives a homogeneous linear system for $\Delta$.
We show that its determinant is positive.
If we change only $\tau_i$, the matrix changes by a matrix of rank one, since $\tau_i$ multiplies only the linear form $T_i$.
Hence the determinant is affine in each $\tau_i$, and we can assume that every $\tau_i$ is zero or one.
\begin{itemize}
    \item If all $\tau_i$ are zero, the determinant is $\prod_i (1 - \gamma_i) + \prod_i \eta_i > 0$, since $n$ is odd.
    \item If all $\tau_i$ are one, it is $\prod_i (1 + \eta_i) - \prod_i \gamma_i > 0$.
    \item Otherwise, for each $i$, at most one of the two entries of the matrix that connect the indices $i - 1$ and $i$ is nonzero, namely the one in row $i$ if $\tau_i = 0$ and the one in row $i - 1$ if $\tau_i = 1$.
    Since the $\tau_i$ are not all equal, we can order the indices such that the matrix is triangular.
    Its diagonal entries $1 - (1 - \tau_i) \gamma_i + \tau_{i + 1} \eta_i$ are positive.
\end{itemize}
It follows that $\Delta = 0$ and $T = 0$, so the equilibrium is the reference profile.

\paragraph{Positive values for all goods.}
We now give each buyer the value $\epsilon^{1 - \nu}$ for each of the other goods, where $\epsilon > 0$ is small.
Let $\epsilon z$ be her bid on such a good, let $\epsilon w$ be the bid at her best response, and let $s > 0$ be the total bid of the other buyers on it.
At the best response, her marginal utility on this good is
\[
    \frac{w^{\nu - 1} s}{(s + \epsilon w)^{1 + \nu}} .
\]
For $\epsilon = 0$, equating it with her Lagrange multiplier, which is then determined by her primary and secondary goods, gives a unique positive $w$.
Hence near the reference profile, the first-order conditions define smooth best responses in these variables for all small $\epsilon \ge 0$.

For $\epsilon = 0$, the bids on the primary and secondary goods follow the dynamics of the ring, and the other variables satisfy $\dot z = w - z$, where $w$ depends only on the bids on the primary and secondary goods.
Thus the linearization is block triangular with the additional eigenvalues $-1$, and the cubic coefficient has the same sign as on the ring.
By continuity, for every sufficiently small $\epsilon > 0$, there is a value of $e$ close to $e_n$ at which a simple pair of eigenvalues crosses the imaginary axis with a nonzero derivative, and the cubic coefficient is still negative.
Hence for slightly smaller $e$, there is a hyperbolic attracting periodic orbit along which all bids are positive.

It remains to show that the equilibrium is unique if $\epsilon$ is sufficiently small and $e$ lies in a small closed interval around $e_n$.
Consider equilibria for a sequence of such markets with $\epsilon \to 0$, and pass to a subsequence along which $e$, all bids, and all shares converge.
We show that the limit is the equilibrium of the ring.

As in the proof of \cref{thm:cycle:blotto}, we compare the limit with deviations to arbitrary positive bids.
If nobody bids on a good in the limit, one of the two buyers who value it on the ring receives less than the whole good and could improve.
Next, suppose that some buyer spends a positive amount in the limit on goods other than her primary and secondary goods.
Her marginal utility on these goods tends to zero, so she could improve by moving part of this amount to her primary or secondary good if other buyers spent a positive amount there.
Hence she must be the only bidder on both of them.
Then the next buyer receives nothing of her primary good, although another buyer bids on it.
By what we just showed, the next buyer spends nothing on goods other than her primary and secondary goods, so she spends her whole budget on her secondary good.
But then she could improve by moving part of it to her primary good, since her marginal utility there is infinite, a contradiction.
Thus in the limit, all buyers spend their budgets on their primary and secondary goods, and the limit is an equilibrium of the ring.

Since the multipliers converge as well, the first-order conditions determine the limits of the scaled bids $z$ on the other goods.
At the equilibrium with $\epsilon = 0$ and $e = e_n$, the linearization has no eigenvalue zero.
By the implicit function theorem, the equilibrium is therefore unique if $\epsilon$ is small and $e$ is close to $e_n$.
\end{proof}

\subsubsection{Fairness Parameters above Two}\label{app:ces:upper}

\begin{proof}
Fix $\alpha > 2$, and let $c = \alpha - 2$.
We choose the parameters of the market in the following order.
We first choose a large even number $L$, then a small $e > 0$, then small values of order $\epsilon^\alpha$ for the goods that a buyer does not value at first, and finally a parameter $C$, which determines the budgets.

\paragraph{The market.}
Let $L \ge 4$ be even.
There are $L + 1$ goods and $L + 1$ groups of buyers with the indices $0, \ldots, L$, which we take modulo $L + 1$.
Each of the groups $0, \ldots, L - 1$ is a pair of identical buyers, and group $L$ consists of a single buyer.
Let $k_i$ be the size of group $i$.
Each member of group $i$ has the budget $\beta_i$ and values only her primary good $i$ and her secondary good $i - 1$.

Fix $0 < e < 1 / 2$ and $C > 0$.
We let $\beta_0 = 1$ and determine the other budgets by
\begin{equation}\label{eq:aces:N6}
    \frac{k_{i + 1} \beta_{i + 1} e}{\beta_i (1 - e)} = C \qquad (0 \le i < L) .
\end{equation}
At the reference profile, every buyer bids the fraction $e$ of her budget on her secondary good and the rest on her primary good.
Thus on good $i < L$, group $i + 1$ bids $C$ times as much as each member of group $i$.
We choose the values such that all marginal utilities are equal to one at this profile.

\paragraph{Uniqueness of the equilibrium.}
We show that the reference profile is the only equilibrium if $e$ is sufficiently small, uniformly for $C$ in any compact subset of $(0, \infty)$.
At every equilibrium, each buyer receives a positive share of both goods that she values, since otherwise her utility would be $-\infty$.
Hence all these bids are positive.
For given totals, a buyer's optimal shares are strictly decreasing in her Lagrange multiplier by \eqref{eq:aces:marginal}.
Thus the two members of a pair have the same multiplier and make the same bids, since their budgets are equal.

Let $y_i$ be the fraction of her budget that a member of group $i$ bids on her secondary good, and let
\[
    u_i = \log \frac{y_i}{e} , \qquad
    \tilde u_i = \log \frac{1 - y_i}{1 - e} , \qquad
    \Phi(z) = z (1 + z)^{\alpha - 2} .
\]
If a buyer bids $x$ on a good and the other buyers bid $s$, her marginal utility divided by her value is $\Phi(s / x) / x$.
For a member of group $i$, the ratio $s / x$ is
\[
    k_i - 1 + A_i \exp(\tilde u_{i - 1} - u_i)
    \qquad \text{and} \qquad
    k_i - 1 + F_i \exp(u_{i + 1} - \tilde u_i)
\]
on her secondary and her primary good, respectively.
Here $A_i$ and $F_i$ are the values of the second terms at the reference profile, so $F_i = C$ for $i < L$.
For all $k \in \{1, 2\}$ and $a > 0$, the derivative of $z \mapsto \log \Phi(k - 1 + a e^z)$ lies in $(0, \alpha - 1]$.
If we compare the logarithms of the marginal utilities with those at the reference profile, the first-order conditions therefore give
\begin{equation}\label{eq:aces:N7}
    (1 + P_i) u_i + Q_i u_{i + 1} = P_i \tilde u_{i - 1} + (1 + Q_i) \tilde u_i
    \qquad \text{with } P_i, Q_i \in (0, \alpha - 1] .
\end{equation}

We first show that all $u_i$ are bounded above by a constant that does not depend on $e$.
Consider $i < L$ with $u_i > 0$.
Then $\tilde u_i < 0$ and $\tilde u_{i - 1} \le -\log(1 - e)$.
Compared with the reference profile, $\log \Phi$ increases by at most $-(\alpha - 1) \log(1 - e)$ on the secondary good.
On the primary good, it decreases by at most $\log \Phi(1 + C) - \log \Phi(1)$, since the ratio $s / x$ is at least one because of the other member of the pair.
This bounds $u_i - \tilde u_i$ and hence $u_i$ from above.

Now suppose that $u_L > 0$, so that $\tilde u_L \le 0$.
We claim that $u_0 \ge \tilde u_L - O(1)$.
This is clear if $u_0 \ge 0$.
Otherwise $\tilde u_0 > 0$, and the claim follows from \eqref{eq:aces:N7} for $i = 0$ and the upper bound on $u_1$, since $P_0 / (1 + P_0) < 1$.
Using this bound in \eqref{eq:aces:N7} for $i = L$, we obtain an upper bound on $u_L$, since $\tilde u_{L - 1} \le -\log(1 - e)$.

Thus $y_i = O(e)$ for all $i$.
Since the derivative of $\tilde u_i$ as a function of $u_i$ is $-y_i / (1 - y_i)$, we obtain $|\tilde u_i| = O(e) |u_i|$.
The matrix on the left side of \eqref{eq:aces:N7} has the determinant $\prod_i (1 + P_i) + \prod_i Q_i \ge 1$, since $L + 1$ is odd, so its inverse is bounded uniformly.
Hence $\|u\| = O(e) \|u\|$, and $u = 0$ if $e$ is sufficiently small.

\paragraph{The limit as $e$ tends to zero.}
We now fix $L$ and $C$ and let $e$ tend to zero.
We consider profiles at which the two members of each pair make the same bids.
For each buyer, we divide the bid on the secondary good by its value $e \beta_i$ at the reference profile.
Let $x$ and $y$ be these normalized bids for the members of the groups $i$ and $i + 1$.

For $1 \le i \le L - 1$, the limiting dynamics are $\dot x = N(x, y) := w(x, y) - x$, where the best response $w$ solves
\begin{equation}\label{eq:aces:N11c}
    \frac{\Phi\big((x + 4 / C) / w\big)}{w \Phi(1 + 4 / C)}
    = \frac{\Phi(1 + C y)}{\Phi(1 + C)} .
\end{equation}
The two sides are the marginal utilities on the secondary and the primary good, divided by their values at the reference profile.
On the secondary good, the partner bids $x$.
By \eqref{eq:aces:N6}, the two members of group $i - 1$ together bid
\[
    \frac{k_{i - 1} \beta_{i - 1} (1 - e)}{\beta_i e} = \frac{k_{i - 1} k_i}{C} = \frac4C
\]
in the same units at the reference profile, and since this is their primary good, their bids change only by a vanishing fraction.
On the primary good, the partner bids as much as the buyer herself, and group $i + 1$ bids $C y$ times as much.

The other two groups follow slightly different equations.
For $i = 0$, the bids of group $L$ on the secondary good are larger than those of group $0$ by a factor that tends to infinity, so the left side of \eqref{eq:aces:N11c} becomes $w^{-\alpha}$.
For $i = L$, there is no partner, group $L - 1$ bids $2 / C$ on the secondary good, and the bids of group $0$ on the primary good are smaller than hers by a factor that tends to zero.
Thus the left side becomes $\Phi(2 / (C w)) / (w \Phi(2 / C))$, and the right side becomes $y$.

In all three cases, the left side is strictly decreasing in $w$.
Moreover, near the reference profile, the vector field in these variables is smooth in $e$ also at $e = 0$, since $\Phi(a z) / \Phi(a) = z \big[(1 + a z) / (1 + a)\big]^{\alpha - 2}$ is smooth in $a$ at $a = 0$ and in $1 / a$ at $1 / a = 0$.

\paragraph{The linearization.}
Differentiating these equations with respect to the logarithms of the normalized bids, we see that the linearization has only two nonzero entries in row $i$, namely $-d_i$ on the diagonal and $-d_i g_i$ in column $i + 1$.
Let
\[
    P = \frac{4}{C + 4} + \frac{2 c}{C + 2} , \qquad
    Q = \frac{C}{C + 1} + \frac{c \, C}{C + 2} .
\]
Then for $1 \le i \le L - 1$, we have $d_i = d$ and $g_i = g$ with
\[
    d = \frac{1 + P}{2 + c (C + 4) / (2 C + 4)} , \qquad
    g = \frac{Q}{1 + P} ,
\]
and for the other two rows,
\[
    d_0 = d_L = 1 , \qquad g_0 = \frac{Q}{\alpha} , \qquad g_L = \frac{1}{2 + 2 c / (C + 2)} .
\]
The difference between the bids of the two members of a pair has an additional negative eigenvalue.
Indeed, a buyer's best response is increasing in her partner's bid on the secondary good, the bids on the primary good do not change in the limit, and the other groups react only to the sum of the two bids.

The other eigenvalues satisfy
\begin{equation}\label{eq:aces:N10}
    \prod_{i = 0}^L \left(1 + \frac{\lambda}{d_i}\right) = -K , \qquad K = \prod_{i = 0}^L g_i .
\end{equation}
Equations of this form are well known for rings with negative feedback; see, e.g., Page and Perez-Carrasco~\cite[equations~(2.8), (2.10), and~(2.11)]{page2018degradation}.
Let $\omega > 0$ be the solution of $\sum_i \arctan(\omega / d_i) = \pi$, and let $K_* = \prod_i \sqrt{1 + \omega^2 / d_i^2}$.
For fixed $d_i$ and $K = 0$, all solutions $\lambda$ are negative.
As $K$ increases, zero never becomes a solution, and the first pair of imaginary solutions is $\pm \ii \omega$ at $K = K_*$, since every other imaginary solution has a larger absolute value and requires a larger $K$.
Hence at $K = K_*$, this pair is simple and all other solutions have negative real parts.
Moreover, $\dd \lambda / \dd \log K = \big(\sum_i (d_i + \lambda)^{-1}\big)^{-1}$ has a positive real part at an imaginary solution.
Since $d_i$ and $1 / d_i$ are bounded uniformly in $L$, we have $\omega = O(1 / L)$ and $\log K_* = O(1 / L)$.

\paragraph{The critical value of $C$.}
Since $Q$ is increasing and $P$ is decreasing in $C$, there is a unique $C_*$ with $g = 1$.
It satisfies $C_* > 2$ and
\[
    c = \frac{(5 C_* + 8)(C_* + 2)}{(C_* + 1)(C_* + 4)(C_* - 2)} .
\]
The number $\log K = (L - 1) \log g + \log(g_0 g_L)$ increases with $C$, and near $C_*$ its derivative is of order $L$.
In contrast, $\log K_*$ and its derivative with respect to $C$ are $O(1 / L)$ near $C_*$, since the $d_i$ are bounded together with their reciprocals and derivatives.
Hence for sufficiently large $L$, there is a unique $C$ near $C_*$ with $K = K_*$, and it satisfies $C = C_* + O(1 / L)$.
At this $C$, the pair crosses the imaginary axis with a positive derivative as $C$ increases.
Indeed, $\ii \omega$ solves \eqref{eq:aces:N10} with $K_*$ in place of $K$ for every $C$, so
\[
    \frac{\dd}{\dd C} \Re \lambda
    = \Re \left[\left(\sum_i \frac{1}{d_i + \ii \omega}\right)^{-1}\right]
    \frac{\dd}{\dd C} \log \frac{K}{K_*} > 0 .
\]

\paragraph{The cubic coefficient for large $L$.}
We show that for large $L$, the cubic coefficient depends only on the function $N$ in the rows $1, \ldots, L - 1$, up to an error that tends to zero.
Consider $N$ for $C = C_*$, and define $F$ near one by $N(F(y), y) = 0$.
Since $g = 1$, we have $N_x = N_y = -d$ and $F'(1) = -1$.
Let
\[
    B_0 = N_{xx} - 2 N_{xy} + N_{yy} , \qquad
    B_1 = N_{xx} - N_{yy} , \qquad
    D_0 = (\partial_x - \partial_y)^3 N
\]
at $(1, 1)$.
As in \cref{app:ces:lower}, differentiating $N(F(y), y) = 0$ twice and three times gives $d F'' = B_0$ and $d F''' = -D_0 + 3 (N_{xy} - N_{xx}) F''$, so
\begin{equation}\label{eq:aces:N11e}
    d \, \mathcal S F(1) = D_0 + \frac{3 B_0 B_1}{2 d} .
\end{equation}

Now consider the crossing for a finite $L$.
Let $v$ and $l$ be a right and a left eigenvector for the eigenvalue $\ii \omega$ with $v_1 = 1$ and $l v = 1$.
Then
\[
    v_{i + 1} = -\frac{1 + \ii \omega / d_i}{g_i} v_i , \qquad
    l_i v_i = \frac{(d_i + \ii \omega)^{-1}}{\sum_k (d_k + \ii \omega)^{-1}} .
\]
In the rows $1, \ldots, L - 1$, the ratio $r = v_{i + 1} / v_i$ is $-1 + O(1 / L)$, so all $|v_i|$ and their reciprocals are bounded uniformly in $L$.
Moreover, $l_i v_i = 1 / L + O(1 / L^2)$ in these rows, and $l_i v_i = O(1 / L)$ in the other two.

Let
\[
    h_{20} = (2 \ii \omega I - J)^{-1} J_2(v, v) , \qquad
    h_{11} = (-J)^{-1} J_2(v, \bar v) .
\]
In the rows $1, \ldots, L - 1$, the linear system for $h_{20}$ is solved by $\chi v_i^2$ and that for $h_{11}$ by $\chi' |v_i|^2$, where $\chi$ and $\chi'$ do not depend on $i$ and are both equal to $B_0 / (2 d) + O(1 / L)$.
For example, $\chi$ is the quotient of $N_{xx} + 2 r N_{xy} + r^2 N_{yy} = B_0 + O(1 / L)$ and $2 \ii \omega + d + d g r^2 = 2 d + O(1 / L)$.

We use the same formulas for $i = L$ and the value zero for $i = 0$.
Then the equations in the rows $0$ and $L$ are violated by bounded amounts.
The necessary corrections solve the homogeneous equations in the rows $1, \ldots, L - 1$, so there they are geometric sequences with ratio $-(1 + 2 \ii \omega / d) / g$ and $-1 / g$, respectively.
They are bounded uniformly in $L$.
Indeed, if we follow the homogeneous equations around the whole ring, the product of all ratios tends to $-1$ in both cases by \eqref{eq:aces:N10}, since $L + 1$ is odd and $\sum_i \arctan(2 \omega / d_i) = 2 \pi + O(1 / L^2)$.
Hence to close the ring, we divide by a number that tends to two.

The corrections contribute only $O(1 / L)$ to \eqref{eq:hopf:cubic}.
In the rows $1, \ldots, L - 1$, the contributions of each of the two corrections form a geometric sequence with ratio $-1 + O(1 / L)$, whose terms are $O(1 / L)$ and largely cancel.
Each of the other two rows contributes $O(1 / L)$.
For the remaining terms in the rows $1, \ldots, L - 1$, we have
\[
    \begin{aligned}
        J_3(v, v, \bar v)_i & = |v_i|^2 v_i \big(D_0 + O(1 / L)\big) , \\
        J_2(\bar v, \chi v^2)_i & = \chi |v_i|^2 v_i \big[N_{xx} + N_{xy} (r^2 + \bar r) + N_{yy} \bar r r^2\big] , \\
        J_2(v, \chi' |v|^2)_i & = \chi' |v_i|^2 v_i \big[N_{xx} + N_{xy} (|r|^2 + r) + N_{yy} r |r|^2\big] ,
    \end{aligned}
\]
and both brackets are equal to $B_1 + O(1 / L)$.
Multiplying by $l_i$, adding the rows, and using \eqref{eq:aces:N11e}, we see that \eqref{eq:hopf:cubic} is equal to
\begin{equation}\label{eq:aces:N11f}
    \left(\frac1L \sum_{i = 1}^{L - 1} |v_i|^2\right) d \, \mathcal S F(1) + O(1 / L) .
\end{equation}
The first factor is bounded away from zero.
So far, we considered only profiles at which the two members of each pair make the same bids.
These profiles form an invariant subspace, and all eigenvalues in the other directions are negative, so \eqref{eq:aces:N11f} also gives the sign of the cubic coefficient for the whole market.

It remains to compute $\mathcal S F(1)$.
In this calculation, let $C = C_*$.
The function $f(t) = \log F(e^t)$ satisfies
\[
    -f(t) + \log \frac{\Phi\big(1 + 4 e^{-f(t)} / C\big)}{\Phi(1 + 4 / C)}
    = \log \frac{\Phi(1 + C e^t)}{\Phi(1 + C)} .
\]
By the chain rule and since $F'(1)^2 = 1$, its Schwarzian derivative at zero is equal to $\mathcal S F(1)$.
Differentiating this equation and substituting the above formula for $c$, we obtain
\[
    \mathcal S F(1) = -\frac{(C - 2) P_8(C)}{2 C^2 (C + 7)^2 (C + 1)^2 (C + 4)^2 (C + 2)^2} ,
\]
where $P_8$ is the polynomial with the coefficients
\[
    3456, \; 17088, \; 31712, \; 29376, \; 14744, \; 4224, \; 804, \; 119, \; 10
\]
in ascending order.
This is an identity of rational functions of $C$ that any computer algebra system can check.
The program \texttt{slicing.py} checks it and \eqref{eq:aces:N11e}.
Since $C > 2$, we have $\mathcal S F(1) < 0$, so \eqref{eq:aces:N11f} is negative for sufficiently large $L$.

We fix such an $L$.
Since the vector field is smooth in $e$ at $e = 0$, the crossing and the sign of the cubic coefficient persist for sufficiently small $e > 0$, with a slightly different critical value of $C$.
We choose $e$ so small that the equilibrium is also unique.

\paragraph{Positive values for all goods.}
Finally, we give each buyer a value of the form $v_0 \epsilon^\alpha$ with a constant $v_0 > 0$ for each of the other goods.
As in \cref{app:ces:lower}, let $\epsilon z$ be her bid on such a good, let $\epsilon w$ be the bid at her best response, and let $s > 0$ be the total bid of the other buyers.
At the best response, her marginal utility on this good is $v_0 s / \big(w^\alpha (s + \epsilon w)^{2 - \alpha}\big)$, which is strictly decreasing in $w$ near the solution for $\epsilon = 0$.
As before, the additional variables only contribute the eigenvalues $-1$ at $\epsilon = 0$, so the crossing and the sign of the cubic coefficient persist for small $\epsilon > 0$, again with a slightly different critical value of $C$.
Hence for slightly larger $C$, there is a hyperbolic attracting periodic orbit along which all bids are positive.

We show that the equilibrium is unique if $\epsilon$ is small and $C$ lies in a small closed interval around the critical value.
Consider equilibria for a sequence of such markets with $\epsilon \to 0$.
The buyers' multipliers are bounded above, since every buyer bids at least her budget divided by the number of goods on some good and \eqref{eq:abudget:N1} is bounded there.
The totals on all goods are bounded away from zero.
Otherwise, consider a good whose total tends to zero.
At least two buyers have this good as their primary or secondary good, and for one of them, the other buyers bid at least half of the total.
By \eqref{eq:aces:marginal}, her marginal utility would tend to infinity, a contradiction.
Then by \eqref{eq:abudget:N1}, all bids on primary and secondary goods are bounded away from zero as well, since otherwise a marginal utility would tend to infinity.
Hence the multipliers are also bounded away from zero, and the bids on all other goods tend to zero.
Thus every limit of the equilibria is an equilibrium of the market in which each buyer values only two goods, which is unique.
Near the critical value of $C$, the linearization at this equilibrium has no eigenvalue zero, so the implicit function theorem gives uniqueness for small $\epsilon$.
\end{proof}

\subsection{Delay Functions with Prescribed Derivatives}\label{app:delays}

In the proofs of \cref{thm:cycle:route,thm:cycle:series}, we first choose the derivatives of the delay functions at the equilibrium loads and then find delay functions with these derivatives.
The first two derivatives must be positive, and otherwise there is no restriction on the first four derivatives.

\begin{lemma}\label[lemma]{lem:delays}
Let $S_* > 0$, $c_1, c_2 > 0$, and $c_3, c_4 \in \R$, and suppose that $c_0 > c_1 S_*$.
There is a smooth, positive, strictly increasing, and strictly convex function $\ell$ on $[0, \infty)$ with $\ell'(0) > 0$ that has the value $c_0$ and the first four derivatives $c_1, \ldots, c_4$ at $S_*$.
Moreover, $\ell$ can be chosen such that it is analytic near $S_*$, the ratio $S \ell''(S) / \ell'(S)$ is bounded, and $\ell$ depends smoothly on any parameter on which $c_0, \ldots, c_4$ depend smoothly.
\end{lemma}

\begin{proof}
We first choose $\ell''$.
Near $S_*$, it is the exponential of the quadratic polynomial for which $\ell''$ and its first two derivatives have the values $c_2$, $c_3$, and $c_4$ at $S_*$.
Outside a short interval around $S_*$, it is a small positive constant, and in between we interpolate by a smooth positive function.
If the interval is sufficiently short and the constant is sufficiently small, the integral of $\ell''$ over $[0, S_*]$ is less than $c_1$.
Integrating $\ell''$ with $\ell'(S_*) = c_1$, we then obtain $\ell'(0) > 0$, and integrating once more with $\ell(S_*) = c_0$ gives $\ell(0) \ge c_0 - c_1 S_* > 0$.
All of these choices can be made smoothly in a parameter.
\end{proof}

We use the freedom in the fourth derivative to control the direction of Hopf bifurcations.
Consider a routing game with user-specific delay functions and an equilibrium at which every user sends a positive amount of traffic over every edge.
Suppose that near the equilibrium loads, all delay functions are smooth and have positive first and second derivatives.
Then each user's cost is strongly convex in her own loads near the equilibrium, and by the implicit function theorem, the best responses are smooth there.
Suppose also that the linearization at the equilibrium has a simple pair of imaginary eigenvalues and that all its other eigenvalues have negative real parts.

\begin{lemma}\label[lemma]{lem:fourth}
In this situation, consider an edge $e$ and a user, or a group of users who have the same speeds, demands, and delay functions and whose deviations in the critical eigenvector are the same.
Let $\ell$ be their delay function on edge $e$, and let $S_*$ be the total load on this edge at the equilibrium.
Suppose that the real part of the critical pair of eigenvalues has a nonzero derivative with respect to $\ell''(S_*)$, where the values and slopes of all delay functions at the equilibrium and all their other second derivatives are kept fixed.
Then the cubic coefficient is an affine function of $\ell''''(S_*)$ with nonzero slope.
In particular, we can make it negative by changing only this fourth derivative, which changes neither the equilibrium nor the linearization.
\end{lemma}

\begin{proof}
Suppose first that there is a single such user $i$, and let $x^*$ be her load on edge $e$ at the equilibrium.
For a deviation $u$ of the profile from the equilibrium, let $T(u)$ be the change in the total load on this edge if she moves to her best response, up to first order in $u$.

Suppose that we increase $\ell''(S_*)$ by a small amount $B$.
To first order in $u$ and in $B$, this changes the marginal cost $\ell(S) + x \ell'(S)$ at her previous best response by $x^* B \, T(u)$, and it does not change her marginal costs on the other edges.
To the same order, her best response changes by $B \, T(u)$ times a fixed vector, which we obtain by solving her linearized first-order conditions.
Hence to first order in $B$, the linearization $J$ changes by the map $u \mapsto B \, T(u) w$, where the vector $w$ is zero in the components of all other users.
Let $q$ and $L$ be the eigenvectors in \eqref{eq:hopf:cubic}.
The derivative of the critical eigenvalue with respect to $B$ at $B = 0$ is $T(q) L w$, so $\Re(T(q) L w) \ne 0$ by assumption.

Suppose now that we increase $\ell''''(S_*)$ by an arbitrary number $B$ instead.
Up to order three in $u$, this changes her marginal cost on edge $e$ at her previous best response by $x^* B \, T(u)^3 / 6$.
We solve the same linear equations for the change in her best response.
Thus $J$ and $J_2$ do not change, and $J_3(u, u', u'')$ changes by $B \, T(u) T(u') T(u'') w$ with the same vector $w$ as above.
Therefore the number in \eqref{eq:hopf:cubic} changes by
\[
    B \, |T(q)|^2 \, \Re\big(T(q) L w\big) ,
\]
which is a nonzero multiple of $B$.

For a group of users, we change their delay functions simultaneously.
At the eigenvector $q$ with the eigenvalue $\lambda$, moving to her best response changes the load of a user $i$ on edge $e$ by $\lambda / a_i$ times her deviation.
The users in the group have the same speeds and the same deviations in $q$, so they have the same number $T(q)$, and the same calculation applies to the sum of the vectors $w$.
\end{proof}

\subsection{Proof of Theorem~\ref{thm:cycle:route}}\label{app:thm:cycle:route:proof}

\begin{proof}
We first compute the linearization of the dynamics at an equilibrium at which every user sends the same amount of traffic over every link.
We then construct the examples with four links and those with three links.
In both cases, we choose the delay functions such that some eigenvalues are close to zero, and we find a pair among them that crosses the imaginary axis.

\paragraph{The linearization.}
Consider $n$ users and $m$ links.
Suppose that every user has demand $m$, and consider the profile at which every user sends one unit of traffic over every link.
Then the total load on every link is $n$.
For each user $i$, we choose a large number $M_i$ and delay functions with $\ell_{ie}(n) = M_i - \ell_{ie}'(n)$ on every link.
Then all of her marginal costs are equal to $M_i$ at this profile.
Hence the profile is an equilibrium, and it is unique, as we explained in \cref{sec:budget:route}.

For each user $i$ and link $e$, let
\[
    H_{ie} = 2 \ell_{ie}'(n) + \ell_{ie}''(n) , \qquad
    c_{ie} = \frac{\ell_{ie}'(n)}{H_{ie}} , \qquad
    \pi_{ie} = \frac{1 / H_{ie}}{\sum_f 1 / H_{if}} .
\]
The derivatives of her marginal cost on link $e$ with respect to her own load and to the other users' load are $H_{ie}$ and $(1 - c_{ie}) H_{ie}$.
Let $u_{ie} = x_{ie} - 1$, and let $Z = \sum_i u_i$ be the vector of the deviations of the total loads.
If we keep the multiplier of user $i$'s demand constraint fixed, her optimal loads change by $-\diag(1 - c_i)(Z - u_i)$.
The adjustment of the multiplier turns this into $-P_i \diag(1 - c_i)(Z - u_i)$ with $P_i = I - \pi_i \one^\top$.
Since $P_i Z = Z$ and $P_i u_i = u_i$, the linearization of the dynamics is
\begin{equation}\label{eq:aroute:R3}
    \dot u_i = -a_i P_i \big[Z + \diag(c_i)(u_i - Z)\big] .
\end{equation}

We can realize all vectors $\pi_i$ with positive entries that sum to one and all numbers $c_{ie} \in (0, 1 / 2)$.
To do so, we choose $H_{ie} = 1 / \pi_{ie}$, $\ell_{ie}'(n) = c_{ie} H_{ie}$, and $\ell_{ie}''(n) = (1 - 2 c_{ie}) H_{ie}$ and apply \cref{lem:delays}.
These delay functions also satisfy the assumptions of \cref{thm:route}, including the bound on $S \ell_{ie}''(S) / \ell_{ie}'(S)$.

\paragraph{Four links.}
Let $n = 3$ and $m = 4$, and fix the speeds.
By a change of the unit of time, we can assume that $a_1 + a_2 + a_3 = 1$.
We use small positive parameters $h$, $\eta$, and $\epsilon$, which we choose in this order, and a parameter $r$ that we vary.
Let
\[
    c_{ie} = \frac{\epsilon D_{ie}}{a_i} , \qquad
    D = \begin{pmatrix}
        1 & 0 & 1 & 0 \\
        0 & 0 & 1 & r \eta \\
        1 & 1 & 0 & 0
    \end{pmatrix} + h \eta \, \one \one^\top .
\]
For now, let the vectors $\pi_i$ be the rows of
\[
    \Pi = \begin{pmatrix}
        1 - v & 0 & 0 & v \\
        0 & 1 & 0 & 0 \\
        0 & 0 & 1 & 0
    \end{pmatrix} ,
    \qquad v = \frac{a_1 + a_2}{a_1 a_2 a_3} \, \eta^2 .
\]
We replace the zeros by small positive numbers at the end.

For $\epsilon = 0$, \eqref{eq:aroute:R3} reads $\dot u_i = -a_i Z$, so $\dot Z = -Z$.
Thus there are three eigenvalues $-1$, and the kernel consists of the six-dimensional space of deviations with $Z = 0$.
The projection onto the kernel along the other eigenvectors maps $u_i$ to $u_i - a_i Z$.
Hence for small $\epsilon > 0$, six eigenvalues $\lambda$ are close to zero, and the numbers $-\lambda / \epsilon$ are the eigenvalues of a matrix that is smooth in $\epsilon$ and tends to the matrix $\mathcal L$ of the linear map
\[
    u_i \mapsto P_i \diag(D_i) u_i - a_i \sum_j P_j \diag(D_j) u_j
\]
on the kernel, where $D_i$ is row $i$ of $D$.
The term $h \eta \one \one^\top$ in $D$ adds $h \eta$ to every eigenvalue of $\mathcal L$.
Let $\mathcal L_0 = \mathcal L - h \eta I$ be the matrix without this term.
Then
\[
    \begin{aligned}
        \det(z I - \mathcal L_0) \big|_{\eta = 0}
        & = z^3 (z - 1)^2 (z - a_1 - a_2) , \\
        \det(\eta z I - \mathcal L_0)
        & = -(a_1 + a_2) \eta^3
        \big[z^3 - (1 - a_2) r z^2 + z - r\big] + O(\eta^4) .
    \end{aligned}
\]
These identities can be checked in the coordinates $u_{ie}$ with $i \le 2$ and $e \le 3$, and the program \texttt{routing.py} expands both determinants symbolically.
More generally, for $v = \chi \eta^2$, the coefficient of $\eta^3$ in the second determinant is
\[
    -(a_1 + a_2) z^3 + (a_1 + a_2)(1 - a_2) r z^2 + a_1 a_2 a_3 \, \chi (r - z) ,
\]
and we have chosen $\chi$ such that this polynomial has the roots $0$ and $\pm \ii$ for $r = 0$.

At $r = 0$, the derivatives of these three roots with respect to $r$ are $1$, $-a_2 / 2$, and $-a_2 / 2$.
Fix a small $h > 0$.
As $\eta$ tends to zero, three eigenvalues of $\mathcal L$ tend to $1$, $1$, and $a_1 + a_2$.
The other three, divided by $\eta$, tend to the roots of the polynomial in brackets plus $h$.
For $r = 2 h / a_2 + O(h^2)$, two of these limits form an imaginary pair, whose real part decreases in $r$ with a nonzero derivative, and the third one is positive.
By the implicit function theorem, this remains true for sufficiently small $\eta > 0$ and then for sufficiently small $\epsilon > 0$, with slightly different values of $r$.
Thus for the linearization \eqref{eq:aroute:R3}, at some $r = r_* > 0$ a simple pair of eigenvalues crosses the imaginary axis with a positive derivative as $r$ increases, and all other eigenvalues have negative real parts.

Finally, we replace the vectors $\pi_i$ by nearby vectors with positive entries.
Then the crossing persists with a slightly different value of $r_*$.
Moreover, we can realize the change in $r$ near $r_*$ by changing only $\ell_{24}''(n)$, as \cref{lem:fourth} requires.
To see this, we fix the values and slopes of all delay functions and all their other second derivatives as they are at $r = r_*$.
For the parameter $r$, we then choose $\ell_{24}''(n)$ such that $H_{24} = \ell_{24}'(n) / c_{24}$, where $c_{24} = \epsilon (r + h) \eta / a_2$.
This also changes $\pi_2$, since the fourth entry is multiplied by a factor proportional to $r + h$ before the vector is normalized again.
However, if the fourth entry is sufficiently small, this effect and its derivative with respect to $r$ are small, so the derivative of the real part remains positive.

By \cref{lem:fourth}, we can now choose $\ell_{24}''''(n)$ such that the cubic coefficient is negative.
Hence for $r$ slightly larger than $r_*$, there is an attracting periodic orbit close to the equilibrium, along which all loads and all best responses are positive.
Moreover, the slopes of the delay functions are positive on $[0, \infty)$, so each user's cost is strongly convex in her own loads, and the best responses are Lipschitz continuous.
By the argument at the beginning of \cref{sec:failure:hopf}, the trajectories from almost every initial profile therefore do not converge for these $r$.
This proves the first claim of the theorem.

\paragraph{Three links.}
Now let $m = 3$.
There are three users $A$, $B$, and $C$ with speed one and a group $G$ of $N$ identical users with speed $g$.
Let $\mu = N g$ be the sum of the speeds in the group.
Fix $\kappa = 1 / 3$.
For small $\delta > 0$ and a parameter $r > 0$, we use the following parameters, where the last row applies to all users in $G$.
\[
    \begin{array}{c|c|c}
        & (c_1, c_2, c_3) & (\pi_1, \pi_2, \pi_3) \\ \hline
        A & (1 / 4, \delta, \delta^2) & (1 - 4 \delta, 0, 4 \delta) \\
        B & (\kappa, \delta^2, \kappa) & (0, 0, 1) \\
        C & (\kappa, \kappa, \delta^2) & (1, 0, 0) \\
        G & (\kappa, \kappa, r \delta / g) & (0, 1, 0)
    \end{array}
\]
To make all entries of the vectors $\pi$ positive, we change them by $O(\delta^2)$, together with their derivatives in $r$.
This does not affect the following calculations.

We first consider deviations that are the same for all users in $G$.
Since each user's deviations sum to zero, we can use the coordinates
\[
    \xi_1 = u_{A1} , \quad \xi_2 = u_{A2} , \quad \xi_3 = u_{B2} , \quad
    \xi_4 = -u_{C3} , \quad \xi_5 = -\sum_{i \in G} u_{i3} ,
\]
together with $u_{B1}$, $u_{C2}$, and $\sum_{i \in G} u_{i1}$.
For $\delta = 0$, \eqref{eq:aroute:R3} gives
\[
    \big(\dot \xi_1, \dot \xi_2, \dot \xi_3, \dot \xi_4, \dot \xi_5\big)
    = \big(-Z_1, \, -Z_2, \, -Z_2, \, -Z_1 - Z_2, \, -\mu (Z_1 + Z_2)\big) ,
\]
and
\[
    \begin{gathered}
        \dot u_{B1} = -\kappa u_{B1} - (1 - \kappa) Z_1 , \qquad
        \dot u_{C2} = -\kappa u_{C2} - (1 - \kappa) Z_2 , \\
        \sum_{i \in G} \dot u_{i1} = -g \kappa \sum_{i \in G} u_{i1} - \mu (1 - \kappa) Z_1 .
    \end{gathered}
\]
The kernel consists of the deviations for which $Z_1$, $Z_2$, $u_{B1}$, $u_{C2}$, and $\sum_{i \in G} u_{i1}$ are zero, i.e., for which the last three coordinates are zero and
\begin{equation}\label{eq:aroute:kernel}
    \xi_4 = -\xi_1 , \qquad \xi_3 + \xi_5 = -\xi_2 .
\end{equation}
Thus it has dimension three.

We show that all other eigenvalues for $\delta = 0$ have negative real parts.
The five variables $Z_1$, $Z_2$, $u_{B1}$, $u_{C2}$, and $\sum_{i \in G} u_{i1}$ satisfy a closed linear system.
Suppose that it has an eigenvalue $z$ with $\Re z \ge 0$.
We eliminate the last three variables.
With
\[
    s = \frac{1 - \kappa}{z + \kappa} , \qquad
    s_G = \frac{\mu (1 - \kappa)}{z + g \kappa} ,
\]
the vector $(Z_1, Z_2)$ is in the kernel of the matrix
\[
    \begin{pmatrix}
        z + 2 + z (s + s_G) & 1 - z s \\
        \mu - z s_G & z + \mu + 2 + z s
    \end{pmatrix} .
\]
But this matrix is strictly diagonally dominant in each row and hence invertible, since $\Re(z s)$ and $\Re(z s_G)$ are nonnegative, $|1 - z s| \le 1$, and $|\mu - z s_G| \le \mu$.
This contradiction proves the claim.

\paragraph{The small eigenvalues for three links.}
For small $\delta > 0$, the three eigenvalues that are zero for $\delta = 0$ are of the form $\delta \lambda$.
We compute the limits of the numbers $\lambda$ as $\delta$ tends to zero.
On the corresponding eigenvectors, the five variables $Z_1$, $Z_2$, $u_{B1}$, $u_{C2}$, and $\sum_{i \in G} u_{i1}$ are of order $\delta$.
We write $Z_1 = \delta \zeta_1$ and $Z_2 = \delta \zeta_2$.
Then to leading order, \eqref{eq:aroute:R3} gives
\[
    \begin{gathered}
        (\lambda + 1) \xi_1 - \xi_2 = -\zeta_1 , \qquad
        (\lambda + 1) \xi_2 = -\zeta_2 , \qquad
        \lambda \xi_3 = -\zeta_2 , \\
        \lambda \xi_4 = -(\zeta_1 + \zeta_2) , \qquad
        (\lambda + r) \xi_5 = -\mu (\zeta_1 + \zeta_2) .
    \end{gathered}
\]
We eliminate $\xi_3$ and $\xi_4$ by \eqref{eq:aroute:kernel} and then $\zeta_1$ and $\zeta_2$, which gives
\[
    \begin{pmatrix}
        2 \lambda + 1 & \lambda & 0 \\
        0 & 2 \lambda + 1 & \lambda \\
        \mu \lambda & 0 & \lambda + r
    \end{pmatrix}
    \begin{pmatrix} \xi_1 \\ \xi_2 \\ \xi_5 \end{pmatrix} = 0 .
\]
Hence the limits of $\lambda$ are the roots of the determinant
\[
    (2 \lambda + 1)^2 (\lambda + r) + \mu \lambda^3
    = (4 + \mu) \lambda^3 + (4 + 4 r) \lambda^2 + (1 + 4 r) \lambda + r .
\]
More precisely, if we eliminate the five variables from the equations for an eigenvector and divide by $\delta$, we obtain a $3 \times 3$ matrix that is smooth in $\delta$, $\lambda$, and $r$ and is equivalent to the one above for $\delta = 0$.
Hence near a simple root, both $\lambda$ and its derivative with respect to $r$ converge.

By the Routh--Hurwitz criterion, all roots have negative real parts if and only if
\[
    (4 + 4 r)(1 + 4 r) - (4 + \mu) r = 16 r^2 + (16 - \mu) r + 4
\]
is positive.
For $\mu > 32$, this quadratic polynomial has two distinct positive zeros.
At each of them, there are a simple pair of imaginary roots and a negative root.
For example, for $\mu = 36$ and $r = 1$ the determinant is $(5 \lambda + 1)(8 \lambda^2 + 1)$.
Near such a zero, the quadratic polynomial is the real part of the pair times a smooth function without zeros.
Hence the pair crosses the imaginary axis with a nonzero derivative in $r$.

Now consider deviations of the users in $G$ that sum to zero, which exist if $N > 1$.
By \eqref{eq:aroute:R3}, they satisfy $\dot u_i = -g P_G \diag(c_G) u_i$, where $P_G$ and $c_G$ are the same for all users in $G$.
Since $P_G$ is the orthogonal projection onto the vectors with sum zero in the inner product with the weights $1 / \pi_{Ge}$, the eigenvalues are negative for all $\delta > 0$.
Thus for sufficiently small $\delta > 0$, the linearization has a simple pair of eigenvalues that crosses the imaginary axis with a nonzero derivative in $r$, while all other eigenvalues have negative real parts.

\paragraph{The attracting periodic orbit on three links.}
Let $r_*$ be the value of $r$ at the crossing.
As for four links, we realize the change in $r$ near $r_*$ by changing only the second derivative of the delay function of the users in $G$ on link $3$ at the equilibrium.
We choose it such that $H_{G3}$ is proportional to $1 / r$.
This also changes $\pi_{G3}$, but since this entry is $O(\delta^2)$, the effect on the calculations above, including the derivative in $r$, is still $O(\delta^2)$.
In the critical eigenvector, all users in $G$ make the same deviations.
Hence by \cref{lem:fourth}, we can choose the fourth derivative of their delay function on link $3$ such that the cubic coefficient is negative.
For $r$ slightly beyond $r_*$, on the side where the equilibrium is unstable, there is thus an attracting periodic orbit along which all loads and all best responses are positive.

This construction works for all $N$ and $g$ with $N g > 32$.
For $N = 1$ and $g = M$, we obtain the example with the speeds $(1, 1, 1, M)$, and for $N = 33$ and $g = 1$, the example with $36$ users and equal speeds.
\end{proof}

\subsection{Proof of Theorem~\ref{thm:cycle:affine}}\label{app:cycle:affine}

\begin{proof}
We first construct a game in which each user chooses a point in a square, and we show that the center is its only equilibrium.
We then construct a network with the following property.
If certain totals of the flows are fixed, the users can still redistribute traffic, and this redistribution is equivalent to the game on squares.
Finally, we replace the fixed totals by large slopes on some edges.
We show that the equilibrium remains unique and that it is unstable for all speeds.
We choose all parameters of the network before the speeds.

Let $k$, $l$, and $R_n$ be as in \cref{app:affine}.
Thus $k + l = n$, and \eqref{eq:affine:cut} is violated if and only if $R > R_n$.

\paragraph{High and low slopes.}
In the worst case for the quadratic form in \cref{sec:gap:affine}, $k$ users have a high slope and $l$ users have a low slope on a resource.
We let these two roles vary across the edges.
We also need edges that only some of the users use at equilibrium.
The slopes on an edge can differ only by a factor of at most $R$, which can be close to one.
Hence such an edge is too expensive for the other users only if sufficiently many users share it.
We therefore form groups of users who always have the same role.
More precisely, we need a partition of the users into groups and a probability distribution over the sets of groups that have the high slope such that
\begin{enumerate}[label=(\roman*)]
    \item the groups with the high slope always contain exactly $k$ users in total,
    \item every group has the high slope with probability $k / n$, and
    \item the size $n_g$ of every group $g$ satisfies $1 + 1 / n_g < R_n$.
\end{enumerate}
By the last property, we will be able to make the edges that are intended for one group too expensive for the other users.

If $n$ is even, we use two groups of size $n / 2$ and give one of them the high slope, each with probability $1 / 2$.
Property~(iii) holds, since $1 + 2 / n < R_n$ by the definition of $R_n$.
If $n$ is odd and $n \le 31$, then $R_n > 2$, so each user can form her own group, and we choose one of the sets of $k$ users uniformly.

Now let $n \ge 33$ be odd, and let $t = \lfloor \sqrt n / 4 \rfloor + 1$.
Since $16 t^2 > n$, the definition of $R_n$ gives $1 + 1 / t < R_n$.
We also have $n \ge 5 t^2 + 6 t$, which follows from $n \ge 33$ if $t = 2$ and from $n \ge 16 (t - 1)^2$ if $t \ge 3$.
Hence we can choose an integer $m_2 \in [2 t + 1, 3 t]$ such that $n - m_2$ is divisible by $t$, and then $m_1 = (n - m_2 (t + 1)) / t$ is an integer with $m_1 \ge 2 t + 3$.
We use $m_1$ groups of size $t$ and $m_2$ groups of size $t + 1$.
Let $y_1$ and $y_2$ be the numbers of groups of the two sizes that have the high slope.
They have to satisfy $t y_1 + (t + 1) y_2 = k$, and we want their expectations to be $m_1 k / n$ and $m_2 k / n$.
The point with these two coordinates lies between two consecutive integer solutions of the equation, which differ by $(t + 1, -t)$.
Since its coordinates are at least $t + 1$ and $t$ away from the ends of $[0, m_1]$ and $[0, m_2]$, respectively, both solutions satisfy $0 \le y_1 \le m_1$ and $0 \le y_2 \le m_2$.
We choose one of them with the right probabilities and then select the groups of each size uniformly.

\paragraph{The game on squares.}
Let $\rho = R_n + \epsilon < R$ for a small $\epsilon > 0$.
We denote the two roles by $H$ and $L$, and we let $\beta_H = \rho$ and $\beta_L = 1$ be the high and the low slope.
For these slopes, the quadratic form on a resource is smallest relative to $\sum_i \beta_i z_i^2$ in the direction~\eqref{eq:affine:dir}, which has a positive entry for each user with the role $H$ and a negative entry for each user with the role $L$.
We choose positive integers $s_H$ and $s_L$ such that for
\[
    c_H = \frac{1}{s_H} , \qquad c_L = -\frac{1}{s_L} ,
\]
the ratio $c_H / c_L$ differs from the ratio of these two entries by at most $\epsilon^2$.
Let $\chi = k \rho c_H^2 + l c_L^2$.

Suppose first that each user chooses only a number $u_i$.
Consider two resources on which user $i$ has the loads $1 + c_{r_i} u_i$ and $1 - c_{r_i} u_i$, where $r_i$ is her role, and take the expectation of the costs over the random roles.
The constant terms of her marginal costs cancel, and the second derivative of her cost with respect to $u_i$ is $4 \chi / n$.
If all other users choose the same number $u$, her optimal choice is $\Gamma_0 u$ with
\[
    \Gamma_0 = -\frac{k (k - 1) \rho c_H^2 + l (l - 1) c_L^2 + k l c_H c_L (\rho + 1)}{2 \chi} .
\]
For this formula, we only need the probabilities of her own role, since given her role, the numbers of other users in each role are fixed.
If $c_H / c_L$ were equal to the ratio of the entries of \eqref{eq:affine:dir}, we would have $\Gamma_0 = 1 - \lambda$ with $\lambda$ from \eqref{eq:affine:factor} for the ratio $\rho$ of the slopes.
Since $\lambda$ is zero for the ratio $R_n$ and has a negative derivative there, it follows that $\Gamma_0 - 1$ is positive and of order $\epsilon$.

Thus if all users choose the same number $u \ne 0$, each of them wants to move slightly farther away from zero.
On its own, this would create other equilibria on the boundary of the action sets.
We therefore let each user choose a point $u_i$ in the square $[-1, 1]^2$, and on a small fraction of the resources, we turn the points of the users in one of the roles by $90$ degrees.
We identify $\R^2$ with $\mathbb C$.
In addition to the roles, we randomly choose an orientation.
With probability $1 - \eta$ we let $U_H = U_L = 1$, and with probability $\eta$ we let $U_H = 1$ and $U_L = \ii$.
We will construct the network such that the best response of user $i$ is the coordinatewise projection of $(B u)_i$ onto the square, where
\[
    B_{ii} = 0 , \qquad
    B_{ih} = -\frac{n}{2 \chi} \, \E \big[\beta_{r_i} c_{r_i} c_{r_h} \overline{U_{r_i}} \, U_{r_h}\big]
    \qquad (i \ne h) .
\]
The expectation is over the roles and the orientation.
If all users choose the same point $u$, then $(B u)_i = \Gamma u$ with
\[
    \Gamma = \Gamma_0 - \eta \, \frac{k l |c_H c_L|}{2 \chi} \big[(\rho + 1) - \ii (\rho - 1)\big] .
\]
We choose $\eta$ such that $\Re \Gamma = 1 + \epsilon^{3/2}$.
Then $\eta$ and $\Im \Gamma$ are positive and of order $\epsilon$.
Thus a common deviation from the center is slightly increased and also turned.

\paragraph{The center is the only equilibrium of the game on squares.}
By property~(ii), the probability that user $i$ has the high slope and user $h$ the low slope does not change if we exchange $i$ and $h$.
Hence $B_{ih} = B_{hi}$.
It follows that $B$ maps the set of profiles at which all users choose the same point into itself, and likewise its orthogonal complement.

Let $\mathcal J = B - I$.
We claim that on the orthogonal complement, the symmetric part of $\mathcal J$ is negative definite, uniformly for all small $\epsilon$.
In the limit $\epsilon = 0$, there is only the first orientation, and $c_H / c_L$ is the ratio of the entries of \eqref{eq:affine:dir}.
Then $-\langle u, \mathcal J u \rangle$ is equal to $n / (2 \chi)$ times the expectation of the quadratic form in \cref{sec:gap:affine} at the vector with the entries $c_{r_i} u_i$, where we add the values for the two coordinates.
For the ratio $R_n$, this form is nonnegative, and it is zero only at multiples of \eqref{eq:affine:dir}.
Hence $-\langle u, \mathcal J u \rangle$ is zero only if all $u_i$ are equal, and the claim follows by continuity.
The skew-symmetric part of $\mathcal J$ has norm $O(\epsilon)$, since it comes only from the second orientation.

Now let $u$ be an equilibrium, let $\bar u$ be the average of the points $u_i$, and let $z_i = u_i - \bar u$.
Since $u_i$ is the projection of $(B u)_i$ onto the square, which contains $\bar u$, we have $\langle (\mathcal J u)_i, z_i \rangle \ge 0$.
Adding this over the users gives $\langle \mathcal J z, z \rangle \ge 0$, so $z = 0$, i.e., all users choose the same point.
Suppose that this point is not zero.
By symmetry under rotations by $90$ degrees, we can assume that it is $(x, y)$ with $x > 0$ and $y \ge 0$.
The second coordinate of $\Gamma (x + \ii y)$ is $y \Re \Gamma + x \Im \Gamma > y$, so $y = 1$.
But then its first coordinate is $x \Re \Gamma - \Im \Gamma \le x + \epsilon^{3/2} - \Im \Gamma < x$ for small $\epsilon$, so $x$ cannot be the first coordinate of the projection.
This contradiction shows that the center is the only equilibrium.

\paragraph{The middle edges of the network.}
We now construct the network.
Every route consists of five edges, and the costs in the game on squares arise on the middle edges, which we describe first.
There is one middle edge $e$ for each combination of
\begin{itemize}
    \item an assignment of roles to the groups and an orientation that have positive probability,
    \item a coordinate $\mu \in \{1, 2\}$ and a sign $\sigma \in \{1, -1\}$, and
    \item an index $j_g \in \{1, \ldots, s_{r_g}\}$ for every group $g$, where $r_g$ is its role in this assignment.
\end{itemize}
The weight $w_e$ of this edge is the probability of the assignment and the orientation divided by $\prod_g s_{r_g}$, and the slope of user $i$ on it is $w_e \beta_{r_i}$.
At the equilibrium that we construct, every user sends one unit of traffic over every middle edge.
For now, each user's demand is the number of middle edges, and we normalize it at the end.

\paragraph{The designated routes.}
For each group $g$, we define below a bipartite graph whose edges are the middle edges.
The network contains an edge from the source to each left vertex of this graph and an edge from each right vertex to the destination.
Moreover, for each middle edge $e$, it contains an edge from the left endpoint $L_g(e)$ of $e$ in this graph to the tail of $e$ and an edge from the head of $e$ to the right endpoint $R_g(e)$.
\Cref{fig:affine} shows the resulting routes through one middle edge.
Every user can use all routes.
However, we will choose the delays such that at the equilibrium she uses only the edges that belong to her own group.
We call the routes with this property her designated routes.
There is one of them for each middle edge.

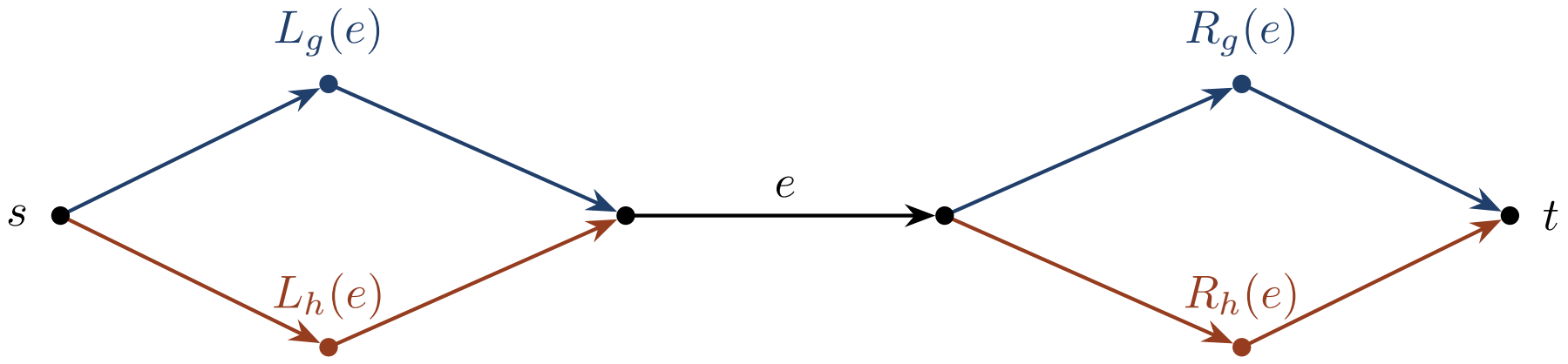
\begin{figure}[htbp]
\centering
\begin{tikzpicture}[x=1.1cm,y=1cm,>=Stealth,thick,font=\small]
  \coordinate (s) at (0,0);
  \coordinate (l) at (3.9,0);
  \coordinate (r) at (6.1,0);
  \coordinate (t) at (10,0);
  \draw[->,shorten >=2pt] (l) -- node[above] {$e$} (r);
  \foreach \g/\y/\col in {g/1/navy,h/-1/rust}{
    \coordinate (L\g) at (1.85,\y);
    \coordinate (R\g) at (8.15,\y);
    \draw[->,\col,shorten >=2pt] (s)--(L\g);
    \draw[->,\col,shorten >=2pt] (L\g)--(l);
    \draw[->,\col,shorten >=2pt] (r)--(R\g);
    \draw[->,\col,shorten >=2pt] (R\g)--(t);
    \fill[\col] (L\g) circle (2pt) node[above=2pt] {$L_{\g}(e)$};
    \fill[\col] (R\g) circle (2pt) node[above=2pt] {$R_{\g}(e)$};
  }
  \foreach \j in {s,l,r,t} \fill (\j) circle (2pt);
  \node[left=3pt] at (s) {$s$};
  \node[right=3pt] at (t) {$t$};
\end{tikzpicture}
\caption{The routes through one middle edge $e$ for two groups $g$ and $h$. Other middle edges can share the vertices $L_g(e)$ and $R_g(e)$, but not the two endpoints of $e$.}\label{fig:affine}
\end{figure}

Suppose that a user uses only her designated routes and that her loads on the edges out of the source and into the destination are fixed.
Then she can still change her loads on the middle edges, as long as the changes sum to zero at every vertex of the bipartite graph of her group.
We choose this graph such that these changes determine a point in the square.

The graph of group $g$ has two components, one for each coordinate $\nu \in \{1, 2\}$ of the square.
As a real matrix, $U_{r_g}$ has exactly one nonzero entry in each row and column, which is $1$ or $-1$.
The middle edge $e$ with the coordinate $\mu$ and the sign $\sigma$ belongs to the component $\nu$ with $(U_{r_g})_{\mu \nu} \ne 0$.
We call $\sigma \operatorname{sign}(c_{r_g}) (U_{r_g})_{\mu \nu}$ the sign of $e$ for group $g$.

The component $\nu$ consists of two left vertices that are connected by disjoint paths, one for each role $r$ and each $j \in \{1, \ldots, s_r\}$.
The path $(r, j)$ contains the middle edges in this component for which the group has the role $r$ and the index $j_g = j$.
We order them such that two edges that differ only in $\sigma$ follow each other and meet at a right vertex, and such that the signs alternate along the path.
On the paths with $r = H$, the first sign is positive, and on the paths with $r = L$, it is negative.

Consider the changes in the loads of a user $i$ in group $g$.
Since they sum to zero at each interior vertex of a path, they alternate in sign along the path.
Hence on every edge of the path $(r, j)$ in component $\nu$, the change is the sign of the edge times a number $q_{i \nu r j}$ that depends only on the path.
At each of the two common endpoints of the paths, the changes sum to zero if and only if
\[
    \sum_{j = 1}^{s_H} q_{i \nu H j} = \sum_{j = 1}^{s_L} q_{i \nu L j} =: t_{i \nu} .
\]
Since both signs occur on every path, the loads are nonnegative if and only if $|q_{i \nu r j}| \le 1$ for all $\nu$, $r$, and $j$.
Let $s = \min\{s_H, s_L\}$.
Then $u_i = (t_{i1} / s, t_{i2} / s)$ can be any point in the square.
Moreover, if user $i$ divides $t_{i \nu}$ equally among the paths with the same role, i.e., if $q_{i \nu r j} = t_{i \nu} / s_r$, then her load on the edge $e$ is
\begin{equation}\label{eq:affine:load}
    1 + \sigma s \, c_{r_i} (U_{r_i} u_i)_\mu .
\end{equation}

\paragraph{The game with fixed totals.}
Consider the game in which the users use only their designated routes, their loads on the edges out of the source and into the destination are fixed at the equilibrium values, and only the costs on the middle edges count.
We show that the profile at which all changes are zero, which we call the center, is its only equilibrium.

Consider the marginal cost of user $i$ with respect to $q_{i \nu r j}$.
The unit loads at the center do not contribute to it, since two edges with the same weight and opposite signs follow each other on every path.
The weights of the edges on the path $(r, j)$ add up to a number that does not depend on $j$.
Let $W_r$ be this number multiplied by $\beta_r$.
Then the marginal cost is the sum of the following terms.
\begin{itemize}
    \item Her own load contributes $2 W_r q_{i \nu r j}$.
    \item Every other member $h$ of her group contributes $W_r q_{h \nu r j}$, since the changes in her loads occur on the same edges with the same signs.
    \item The other groups contribute a term that depends only on the points $u_h$ of their members and not on $j$, since for given $j_g = j$, the indices of the other groups are uniformly distributed.
\end{itemize}

Suppose first that all other users divide their numbers $t_{h \nu}$ equally.
Then for given $t_{i1}$ and $t_{i2}$, it is optimal for user $i$ to divide them equally as well.
By \eqref{eq:affine:load}, her cost as a function of $u_i$ has the Hessian $(4 s^2 \chi / n) I$, and the derivative of its gradient with respect to $u_h$ is $2 s^2 \, \E \big[\beta_{r_i} c_{r_i} c_{r_h} \overline{U_{r_i}} \, U_{r_h}\big]$.
Hence her best response is the projection of $(B u)_i$ onto the square, as we required above.

In general, let $\tilde q_{i \nu r j}$ be the difference between $q_{i \nu r j}$ and its average over $j$.
By the terms above, the marginal cost of user $i$ with respect to $u_i$ does not depend on these variables.
Near the center, where the constraints $|q_{i \nu r j}| \le 1$ do not bind, her best response in these variables is
\begin{equation}\label{eq:affine:division}
    -\frac12 \sum_h \tilde q_{h \nu r j} ,
\end{equation}
where $h$ ranges over the other members of her group.

Now consider any equilibrium of the game with fixed totals.
A user's best response is the projection of $-1 / 2$ times the vector of the other users' total loads onto her set of feasible loads, in the inner product with the slopes as weights.
Two members of the same group have the same slopes and the same set of feasible loads, and the two projected vectors differ by half of the difference between their own loads.
Since a projection does not increase distances, their loads are equal.
Suppose that these loads are not divided equally.
If a member $i$ of group $g$ moves toward equal division without changing $t_{i1}$ and $t_{i2}$, then the derivative of her cost is $-(n_g + 1) \sum_{\nu, r, j} W_r \tilde q_{i \nu r j}^2 < 0$, a contradiction.
Hence all users divide equally, and by the result for the game on squares, the equilibrium is the center.

\paragraph{The delays on the other edges.}
We now drop the constraint on the totals and choose the delays on the other edges.
On the edges that belong to group $g$, its members have the following slopes.
\begin{itemize}
    \item On the edge from the source to a left vertex with degree $f$ in the bipartite graph, the slope is $M / ((n_g + 1) f)$.
    \item On the edge from a right vertex to the destination, it is $\big(M - (n + 1) w_e \beta_{r_g}\big) / (2 (n_g + 1))$, where $e$ is one of the two middle edges at this vertex. For both of these edges, $w_e$ and the role of the group are the same.
    \item On every edge between a left or right vertex and an endpoint of a middle edge, it is $\tau / (n_g + 1)$.
\end{itemize}
For all other users, we multiply these slopes by a number $\rho_0$ with $\max_g (1 + 1 / n_g) < \rho_0 < R_n$, which exists by property~(iii).
We choose $M$ large and $\tau > 0$ small.
Then all slopes are positive, and on every edge the largest slope is at most $R$ times the smallest.

Consider the profile at which every user sends one unit over each of her designated routes, which we again call the center.
It is an equilibrium.
Indeed, each designated route of a user has the marginal cost $2 M + 2 \tau$.
On an edge that belongs to another group $g$ and leaves the source or enters the destination, her marginal cost is $\rho_0 n_g M / (n_g + 1)$ up to a bounded term, and $\rho_0 n_g / (n_g + 1) > 1$.
Hence every other route has a larger marginal cost if $M$ is sufficiently large.

\paragraph{All equilibria are close to the center.}
Consider equilibria for a sequence of parameters with $M \to \infty$ and $\tau \to 0$ that converge to a profile $x$.
We show that $x$ is the center.
If we divide all costs by $M$, then in the limit only the first and the last edge of each route have positive slopes, and the ratios of the slopes on them are less than $R_n$.
By \eqref{eq:affine:factor}, each user's loads on these edges are the same at all equilibria of the limiting game.
Since the center is an equilibrium along the sequence, the loads on these edges converge to those at the center.
Hence a user's marginal cost on such an edge, divided by $M$, tends to one if the edge belongs to her own group, and otherwise it tends to a number larger than one.
Thus for large $M$, she uses only her designated routes, since otherwise she could replace a route by the designated route through the same middle edge.

It remains to show that $x$ is an equilibrium of the game with fixed totals.
Let $x'$ be an equilibrium in the sequence at which only designated routes are used, and let $y$ be any profile of this game.
Since $x'$ is an equilibrium, the inner products of the users' marginal costs at $x'$ with $y_i - x_i'$ have a nonnegative sum over the users.
We subtract from this sum the corresponding inner products with the marginal costs at the center.
They are zero, since at the center, all designated routes of a user have the same marginal cost.
On a first or last edge, only the members of one group send traffic, and they have the same slope $\beta$.
If $d_i$ are the deviations of their loads from the center, this edge contributes
\[
    -\beta \left[\sum_i d_i^2 + \left(\sum_i d_i\right)^2\right] \le 0 .
\]
Hence the contributions of all other edges have a nonnegative sum.
In the limit, the edges with slopes of order $\tau$ do not contribute.
On the middle edges, the marginal costs at the center do not contribute in the limit either, since they are the same on the two edges at each right vertex, and the entries of $y_i - x_i$ sum to zero there.
Thus the marginal costs of the middle edges at $x$ have a nonnegative inner product with $y - x$ for every such $y$.
This means that $x$ is an equilibrium of the game with fixed totals, i.e., the center.

\paragraph{Best responses near the center.}
Consider first profiles at which only designated routes are used.
Then a user's loads on the middle edges determine all of her loads.
Let $C$ be the linear map from the changes in these loads, which sum to zero, to the changes in her loads on the first and last edges.
On the kernel of $C$, we use the coordinates $u_i$ and $\tilde q_i$ from above.
On its orthogonal complement, we use orthonormal coordinates $y_i$, which are the same for all members of a group.

Let $x_h$ be the changes in the loads of the other users, and let $b_i$ be the resulting change in the best response of user $i$.
If her loads on all designated routes are positive, the first-order conditions are
\[
    M C^\top D_0 \Big(2 C b_i + \sum_h C x_h\Big) + (\text{terms with bounded coefficients}) = 0 ,
\]
where $h$ ranges over the other members of her group and $D_0$ is a positive diagonal matrix.
We divide the equations for the coordinates $y_i$ by $M$.
As $M$ tends to infinity, they determine these coordinates of $b_i$ as $-\frac12 \sum_h y_h$.
The equations on the kernel of $C$ do not contain $M$.
Since the costs on the middle edges are strictly convex on this kernel, they determine the other coordinates of $b_i$.

Thus as $M \to \infty$ and $\tau \to 0$, the derivative of $b(x) - x$ converges.
By the calculation for the game with fixed totals, the limiting best response depends only on the variables $u$ and $y$ in the coordinates $u_i$, only on $\tilde q$ and $y$ in the coordinates $\tilde q_i$, and only on $y$ in the coordinates $y_i$.
In the order $(u, \tilde q, y)$, the limit is therefore a block upper triangular matrix.
Its first diagonal block is $\mathcal J$.
The other two diagonal blocks have the entries $-I$ on the diagonal and $-I / 2$ for each pair of members of the same group, by \eqref{eq:affine:division} and the formula for $y_i$.
They are symmetric, and their eigenvalues are at most $-1 / 2$.

Among the profiles at which only designated routes are used, there is a neighborhood of the center that does not depend on $M$ and $\tau$ and has the following property for sufficiently large $M$ and small $\tau$.
The formulas above give positive loads on all designated routes, and every other route has a larger marginal cost.
Hence they give the best responses in this neighborhood.
The limiting matrix is invertible.
Indeed, $\mathcal J$ multiplies every profile at which all users choose the same point by $\Gamma - 1 \ne 0$, and its symmetric part is negative definite on the orthogonal complement of these profiles.
Thus the center is the only equilibrium in this neighborhood.
We have shown that for large $M$ and small $\tau$, every equilibrium uses only designated routes and lies in this neighborhood.
This proves that the equilibrium is unique.

For such $M$ and $\tau$, we now consider all profiles close to the center, including those at which other routes are used.
At such a profile, the loads on the first and last edges are not determined by those on the middle edges, so we cannot use the formulas above.
By continuity, however, each user's best response still sends positive amounts over all of her designated routes and nothing over the others.
Among the flows with this property, it minimizes a quadratic function in which the loads of the other users appear only in the linear terms.
Hence it is an affine function of the profile, and the dynamics near the center are affine.
Moreover, all best responses are combinations of designated routes.
Therefore the component of user $i$'s deviation that designated routes cannot produce decays exponentially with exponent $a_i$ and contributes only the eigenvalue $-a_i$.
For all other eigenvalues, it suffices to study profiles at which only designated routes are used.

\paragraph{Instability for all speeds.}
Let $J_{M, \tau}$ be the derivative of $b(x) - x$ at the center, restricted to profiles at which only designated routes are used.
The limiting matrix has two eigenvalues with positive real parts, which are $\Gamma - 1$ and its complex conjugate, and all of its other eigenvalues have negative real parts.
Hence for unit speeds, large $M$, and small $\tau$, the linearization has exactly two eigenvalues with positive real parts.
We show that for suitable $M$ and $\tau$, no eigenvalue has real part zero for any speeds, so the number of eigenvalues with positive real parts is the same for all speeds.

Multiplying all speeds by the same constant only rescales time, so we can assume that their reciprocals sum to $n$.
Let $\Theta$ be the diagonal matrix that multiplies the coordinates of each user by the reciprocal of her speed.
The linearization of the dynamics is $\Theta^{-1} J_{M, \tau}$.
If it has the eigenvalue $\ii \omega$ for some $\omega \in \R$, then $J_{M, \tau} - \ii \omega \Theta$ is singular.

Let $N$ be one of the last two diagonal blocks of the limiting matrix.
Since $\Re \langle (N - \ii \omega \Theta) z, z \rangle \le -\|z\|^2 / 2$, the inverse of $N - \ii \omega \Theta$ has norm at most two for all $\omega$ and $\Theta$.
Hence for fixed $\epsilon$, large $M$, and small $\tau$, we can eliminate the variables $\tilde q$ and $y$ from the equation $(J_{M, \tau} - \ii \omega \Theta) z = 0$.
Since the blocks of $J_{M, \tau}$ below the diagonal tend to zero and the others stay bounded, we can choose $M$ and $\tau$ for each small $\epsilon$ such that for all $\omega$ and $\Theta$, such a $z \ne 0$ gives a complex unit vector $v$ in the coordinates $u$ with
\[
    \|(\mathcal J - \ii \omega \Theta) v\| \le \epsilon^2 .
\]
We show that this is impossible if $\epsilon$ is sufficiently small.
Let $v'$ be the orthogonal projection of $v$ onto the orthogonal complement of the profiles at which all users choose the same point.
We use the following three consequences.
\begin{itemize}
    \item The real part of the inner product of $(\mathcal J - \ii \omega \Theta) v$ and $v$ involves only the symmetric part of $\mathcal J$, which is $\epsilon^{3/2}$ times the identity on the profiles at which all users choose the same point and uniformly negative definite on their orthogonal complement. Since this real part is $O(\epsilon^2)$, $\|v'\|^2$ is bounded above and below by positive constants times $\epsilon^{3/2}$.
    \item Hence $\langle \Theta v, v \rangle$ tends to one, uniformly in $\Theta$, since the entries of $\Theta$ are at most $n$ and have average one. The imaginary part of the same inner product then gives $|\omega| = O(\epsilon)$, since the skew-symmetric part of $\mathcal J$ is $O(\epsilon)$.
    \item Projecting $(\mathcal J - \ii \omega \Theta) v$ onto the orthogonal complement gives $\|\mathcal J v'\| = O(\epsilon)$ and hence $\|v'\| = O(\epsilon)$.
\end{itemize}
The first and the last statement contradict each other for small $\epsilon$.
Thus the linearization has no eigenvalue with real part zero for any speeds.
Since the set of positive speeds is connected, it has exactly two eigenvalues with positive real parts for all speeds.

Each user's best response is the projection of an affine function of the profile onto a polytope, so it is Lipschitz continuous.
Hence by the argument at the beginning of \cref{sec:failure:hopf}, the trajectories from almost every initial profile do not converge.
Finally, we divide all flows and demands by the common demand.
Since all delays are proportional to the loads, this does not change the best responses.
\end{proof}

\subsection{Proof of Theorem~\ref{thm:cycle:series}}\label{app:series}

\begin{proof}
We call the two users $R$ and $B$.
We first show that for all delay functions considered in the theorem, the equilibrium is unique.
We then choose the derivatives of the delay functions at the equilibrium.
If each user's best response reacts to the other user's loads almost one to one, the stability of the equilibrium depends on the sum of two matrices, one for each user.
Each of these matrices has positive eigenvalues, but we choose them such that their sum has a pair of eigenvalues with negative real parts.

We consider an equilibrium at which each user sends $1 / 2$ over the bypass and $1 / 4$ over each of the other edges.
Let $z$ be the change in the amount that a user sends through the three stages, and let $u_1$, $u_2$, and $u_3$ be the changes in her loads on the first edges of the stages.
The changes in her edge flows are
\[
    X(z, u_1, u_2, u_3) = (-z, \; u_1, z - u_1, \; u_2, z - u_2, \; u_3, z - u_3) .
\]
All nonnegative edge flows of this form are feasible.
For example, she can choose an edge at each stage independently, with probabilities proportional to the loads.
We describe her action by her edge flows.

\paragraph{Uniqueness.}
The marginal cost $\ell(S) + x \ell'(S)$ is strictly increasing in both the own load $x$ and the total load $S$.
We use an argument of Bhaskar, Fleischer, Hoy, and Huang~\cite[Lemma~3.3 and Section~5]{bhaskar2009equilibria}.
Consider two equilibria, and suppose that the two flows of some user through the stages are different.
By exchanging the equilibria or the names of the users if necessary, we can assume that from the first to the second equilibrium, $R$'s flow through the stages strictly increases and the total flow through the stages does not decrease.

We claim that at each stage there is an edge on which $R$'s flow strictly increases and the total flow does not decrease.
Suppose not, and consider an edge of this stage on which $R$'s flow increases.
Then the total flow on this edge decreases.
On the other edge, the total flow then increases, so $R$'s flow does not increase there.
Thus $B$ moves traffic from the first edge, where her marginal cost decreases, to the second edge, where her marginal cost increases.
Since she uses the first edge at the first equilibrium and the second edge at the second equilibrium, this contradicts her optimality conditions.

Now choose such an edge at each stage.
Along the resulting path, $R$'s marginal cost strictly increases, whereas her marginal cost on the bypass strictly decreases.
But she uses the bypass at the first equilibrium and the path at the second one, which contradicts her optimality conditions.
Hence each user's flow through the stages is the same at both equilibria.
Then each stage is a game on two parallel links with fixed demands, whose equilibrium is unique.

\paragraph{Choosing the derivatives.}
For each user, we choose a large number and let her marginal cost at the equilibrium be equal to it on each of the six edges in the stages and equal to three times this number on the bypass.
Then all of her paths have the same marginal cost, so the profile is an equilibrium.

For a user and an edge on which she sends $x^* > 0$ at the equilibrium, let $H = 2 \ell' + x^* \ell''$ be the derivative of her marginal cost with respect to her own load.
The derivative with respect to the other user's load is $\ell' + x^* \ell''$, and we write it as $(1 - \delta d) H$.
We can choose $H > 0$ and $d > 0$ for every edge and every sufficiently small $\delta > 0$.
Indeed, we let $\ell' = \delta d H$ and $\ell'' = (1 - 2 \delta d) H / x^*$ and apply \cref{lem:delays}.
Since the slopes are positive, each user's cost is strongly convex in her own loads, so her best response is Lipschitz continuous, and near the equilibrium it is smooth.

Consider one user, and let $\mathcal H$ and $\mathcal D$ be the diagonal matrices with the entries $H$ and $d$ for the seven edges.
By the first-order conditions, the derivative of her best response in the coordinates $(z, u_1, u_2, u_3)$ is
\[
    -I + \delta \mathcal L , \qquad
    \mathcal L = (X^\top \mathcal H X)^{-1} X^\top \mathcal H \mathcal D X .
\]
Thus $\mathcal L$ maps a change $y$ to the vector $y'$ for which $X y'$ is closest to $\mathcal D X y$ in the norm with the weights $\mathcal H$.

We need an explicit formula for $\mathcal L$.
Let $H_0$ and $d_0$ belong to the bypass, and let $H_{j1}, H_{j2}$ and $d_{j1}, d_{j2}$ belong to the two edges of stage $j$.
Let
\[
    p_0 = H_0 , \qquad
    p_j = \frac{H_{j1} H_{j2}}{H_{j1} + H_{j2}} , \qquad
    s_j = \frac{H_{j1}}{H_{j1} + H_{j2}} \qquad (j = 1, 2, 3) .
\]
Multiplying all numbers $H$ of a user by a constant does not change $\mathcal L$, so we can assume that $\sum_{j = 0}^3 p_j = 1$.
Otherwise, we can choose $p_j > 0$ and $s_j \in (0, 1)$ freely, since $H_{j1} = p_j / (1 - s_j)$ and $H_{j2} = p_j / s_j$.
If we first minimize the distance for a given flow through the stages and then choose this flow, we see that $\mathcal L (z, u_1, u_2, u_3) = (z', u_1', u_2', u_3')$ with
\[
    \begin{aligned}
        z' & = p_0 d_0 z + \sum_{j = 1}^3 p_j \big[d_{j1} u_j + d_{j2} (z - u_j)\big] , \\
        u_j' & = s_j d_{j1} u_j + (1 - s_j) \big[z' - d_{j2} (z - u_j)\big] .
    \end{aligned}
\]

We choose parameters close to the following limiting case, in which $d_{j2} = 0$ at every stage.
\[
    \begin{array}{c|c|c|c|c}
        & (p_0, p_1, p_2, p_3) & (s_1, s_2, s_3) & d_0 & (d_{11}, d_{21}, d_{31}) \\ \hline
        R & (1 / 20, 19 / 20, 0, 0) & (1, 0, 1) & 20 & (1, 0, 0) \\
        B & (0, 0, 19 / 20, 1 / 20) & (0, 1, 0) & 0 & (0, 10, 4)
    \end{array}
\]
We multiply all numbers $d$ of user $R$ by a parameter $r > 0$.
With $T = z + 19 u_1 / 20$ and $W = 19 u_2 / 2 + u_3 / 5$, the matrices of the two users then add up to $\mathcal L_R + \mathcal L_B = \mathcal L(r)$ with
\[
    \mathcal L(r) (z, u_1, u_2, u_3) = (r T + W , \; r u_1 + W , \; r T + 10 u_2 , \; W) .
\]
The characteristic polynomial of $-\mathcal L(r)$ is $\xi^4 + c_3 \xi^3 + c_2 \xi^2 + c_1 \xi + c_0$ with
\[
    c_3 = 2 r + \frac{51}{5} , \qquad
    c_2 = r^2 + \frac{15 r}{8} + 2 , \qquad
    c_1 = \frac{7 r^2}{10} + 4 r , \qquad
    c_0 = 2 r^2 .
\]
All coefficients are positive, and
\[
    c_3 c_2 c_1 - c_1^2 - c_3^2 c_0 = \frac{r}{80} (8 r^2 + 17 r - 136)(14 r^2 + 63 r - 48) .
\]
For $r = 1$, this expression is negative.
By the Routh--Hurwitz criterion, $-\mathcal L(1)$ then has two eigenvalues with positive real parts and two with negative real parts, and since the coefficients are positive, the first two are not real.

The last factor has a unique positive zero $r_*$, which lies between $1 / 2$ and $3 / 4$.
At $r = r_*$, the characteristic polynomial is equal to $(\xi^2 + c_1 / c_3)(\xi^2 + c_3 \xi + c_3 c_0 / c_1)$, so there is a simple pair of imaginary eigenvalues and the other two have negative real parts.
Since $r_*$ is a simple zero, the real part of the pair has a nonzero derivative with respect to $r$ there.

We now replace the weights $p_j$ by positive numbers, the numbers $s_j$ by numbers strictly between zero and one, and the numbers $d$ that are zero by positive numbers.
If the changes are sufficiently small, all properties above persist, with a slightly different value of $r_*$.
We fix these parameters.
To vary $r$, we divide all numbers $H$ of user $R$ by $r$.
Then the slopes $\ell' = \delta d H$ do not change, so $r$ changes only the second derivatives of the delay functions of user $R$ at the equilibrium.

\paragraph{Stability of the equilibrium.}
The derivatives of the best responses of $R$ and $B$ are $-I + \delta \mathcal L_R$ and $-I + \delta \mathcal L_B$, where $\mathcal L_R$ depends on $r$.
Eliminating one of the users from the linearization of the dynamics, we see that its eigenvalues $\lambda$ are the solutions of
\begin{equation}\label{eq:series:char}
    \left(1 + \frac{\lambda}{a_R}\right) \left(1 + \frac{\lambda}{a_B}\right) = \mu ,
\end{equation}
where $\mu$ ranges over the eigenvalues of
\[
    (-I + \delta \mathcal L_B)(-I + \delta \mathcal L_R)
    = I - \delta (\mathcal L_R + \mathcal L_B) + \delta^2 \mathcal L_B \mathcal L_R .
\]
For small $\delta$, these eigenvalues are of the form $\mu = 1 + \delta \xi + O(\delta^2)$, where $\xi$ is an eigenvalue of $-\mathcal L(r)$.

First let $r = 1$.
We choose $\delta$ so small that two of the numbers $\mu$ have a real part larger than one and the other two have absolute value less than one.
This choice does not depend on the speeds.
If $\Re \mu > 1$, then for all speeds, one solution of \eqref{eq:series:char} has a positive and the other one a negative real part, as we showed for the example in \cref{sec:failure:blotto}.
If $|\mu| < 1$, both solutions have negative real parts, since the left side of \eqref{eq:series:char} has absolute value at least one for $\Re \lambda \ge 0$.
Hence for all speeds, some eigenvalues have positive real parts and none has real part zero.
By the argument at the beginning of \cref{sec:failure:hopf}, this proves the first claim of the theorem.

Now fix the speeds and consider $r$ close to $r_*$.
For small $\delta$, each eigenvalue $\mu$ gives one solution of \eqref{eq:series:char} close to $-(a_R + a_B)$ and one of the form
\[
    \lambda = \frac{\delta a_R a_B}{a_R + a_B} \xi + O(\delta^2) .
\]
All of these expansions can be differentiated with respect to $r$.
Hence if we fix a sufficiently small $\delta$, then for some $r$ close to $r_*$ a simple pair of eigenvalues crosses the imaginary axis with a nonzero derivative, and all other eigenvalues have negative real parts.
Since $r$ changes only second derivatives of the delay functions of user $R$, the real part of this pair has a nonzero derivative with respect to at least one of them.
By \cref{lem:fourth}, we can choose the fourth derivative of the corresponding delay function such that the cubic coefficient is negative.
Hence for $r$ slightly beyond this value, on the side where the equilibrium is unstable, there is an attracting periodic orbit.
It is so close to the equilibrium that all loads and best responses are positive along it.
\end{proof}

\section{Perturbing a Family of Periodic Orbits}\label{app:strong}

This section contains the proofs for \cref{sec:failure:family}.
In each construction, the dynamics in suitable units depend on a small parameter.
When this parameter is zero, there is a family of periodic orbits, and we compute to first order in the parameter how a trajectory moves from one of them to the next in one turn.

To prove that a periodic orbit is attracting, we use the following fact.
Let $d_i$ be the dimension of player $i$'s action.
Since her best response does not depend on her own action, the vector field in~\eqref{eq:br} has the constant divergence $-\sum_i a_i d_i$ wherever the best responses are differentiable.
By Liouville's formula, the derivative of the return map at a periodic orbit with period $T$ therefore has the determinant
\begin{equation}\label{eq:family:det}
    \exp\Big(-T \sum_i a_i d_i\Big) < 1 .
\end{equation}
In other words, the product of the Floquet multipliers of the orbit is less than one.

\subsection{Proof of Theorem~\ref{thm:cycle:strong}}\label{app:thm:cycle:strong:proof}

\begin{proof}
We first construct the game for two players and then the one for three players.

\paragraph{Two players: the game.}
Let $x \in \R$ be the action of the first player and $y = (z, v) \in \R^2$ the action of the second player, and let $h = a_2 / a_1$.
We first define a function $Q$ that will make the second player's best response move along a curve when $x$ varies.
Let $\chi$ be a smooth function on the plane with compact support that is even in its first argument and equal to one on $[-2, 2]^2$, and let
\[
    Q^*(p, q) = \frac{p^2 + q^2}{2} + \eta \, \chi(p, q) \left(p^2 - \frac12\right) q .
\]
We fix $\eta \in (0, 1)$ so small that $I / 2 \preceq D^2 Q^* \preceq 3 I / 2$ everywhere, and we let $Q$ be the convex conjugate of $Q^*$.
Then $\nabla Q$ is the inverse of $\nabla Q^*$, we have $D^2 Q \succeq 2 I / 3$, and
\[
    \nabla Q^*(x, 0) = \left(x, \, \eta \left(x^2 - \frac12\right)\right) \qquad (|x| \le 2) .
\]

Next, let $L(z, v)$ be the function $z [8 (1 + h) v - 4 v^2] / \eta$ multiplied by a smooth function with compact support that is equal to one on $[-2, 2]^2$.
Let $P(y) = M \sqrt{1 + \|y\|^2}$ for a constant $M$ that we choose below.
For a large parameter $K$, the utilities of the two players are
\[
    u_1 = -\frac{x^2}{2} - K x z + x L(y) , \qquad
    u_2 = K x z - \frac{K^2}{h} \, Q\left(\frac{h y}{K}\right) - P(y) .
\]
The terms $-K x z$ and $K x z$ produce the rotation, and they cancel from the symmetric part of the Jacobian of $F$.
This symmetric part has the diagonal blocks $1$ and $h D^2 Q(h y / K) + D^2 P(y)$ and the off-diagonal block $-\nabla L(y) / 2$.
The smallest eigenvalue of $D^2 P(y)$ is $M (1 + \|y\|^2)^{-3/2}$, and $L$ has compact support, so we can choose $M$ such that $D^2 P \succeq \nabla L \nabla L^\top / 4$ everywhere.
Then the Schur complement of the first diagonal block is at least $2 h I / 3$.
Since $\nabla L$ is bounded, it follows that the game is strongly monotone on every product of boxes, with a constant that does not depend on $K$.

\paragraph{Two players: the dynamics.}
Let $\epsilon = 1 / K$.
We measure time in units of $1 / (a_1 K)$ and use primes for derivatives with respect to this time.
Let $w_\epsilon(x)$ be the second player's best response without the constraints of a box, multiplied by $h / K$.
Her first-order condition is
\[
    \nabla Q(w_\epsilon) + \epsilon M \frac{w_\epsilon}{\sqrt{h^2 \epsilon^2 + \|w_\epsilon\|^2}} = (x, 0) .
\]
For $\epsilon = 0$ and $|x| \le 2$, it has the solution $w_0(x) = (x, \, \eta (x^2 - 1 / 2))$, which is never zero.
By the implicit function theorem, $w_\epsilon(x)$ is a smooth function of $\epsilon \ge 0$ and $x$ for $|x| \le 3 / 2$ and small $\epsilon$.

For each of the three coordinates $x$, $z$, and $v$, we now use the interval $[-10 K (1 + 1 / h), \, 10 K (1 + 1 / h)]$.
If $|x|$, $|z|$, and $|v|$ are at most $3 / 2$ and $K$ is large, then the first player's optimal action $-K z + L(z, v)$ and the second player's optimal action $K w_\epsilon(x) / h$ are in the interior of these intervals.
Hence in this region, the dynamics are
\begin{equation}\label{eq:strong:two}
    x' = -z + \epsilon [L(z, v) - x] , \qquad
    (z', v') = w_\epsilon(x) - h \epsilon \, (z, v) .
\end{equation}

The Nash equilibrium is outside this region.
Since $Q$ is even in its first argument, the first coordinate of $w_\epsilon(0)$ is zero.
Thus if $x = 0$ and $y = K w_\epsilon(0) / h$, then $z = 0$ and hence $L(z, v) = 0$, so the first player's best response is also zero.
This equilibrium is in the interior of the boxes, since $w_\epsilon(0)$ tends to $(0, -\eta / 2)$.
It is unique by strong monotonicity and locally attracting by \cref{thm:rosen}.

\paragraph{Two players: the periodic orbit.}
For $\epsilon = 0$, the dynamics \eqref{eq:strong:two} are the ones that we described in \cref{sec:failure:rosen}.
The trajectory that starts at $x = A > 0$, $z = 0$, and $v = V$ is
\[
    x = A \cos \tau , \qquad z = A \sin \tau , \qquad
    v = V + \eta \left[\frac{(A^2 - 1) \tau}{2} + \frac{A^2 \sin(2 \tau)}{4}\right] .
\]
For $(A, V) = (1, 0)$, it is periodic and stays in the region above.
For $(A, V)$ close to $(1, 0)$ and small $\epsilon$, let $A^+$ and $V^+$ be the values of $x$ and $v$ when the trajectory first returns to a point with $z = 0$ and $x > 0$.
They are smooth functions of $A$, $V$, and $\epsilon$.
At $\epsilon = 0$, we have $A^+ = A$ and $V^+ - V = \pi \eta (A^2 - 1)$.
Hence the quotient
\[
    \Delta(A, V, \epsilon) = \frac{A^+ - A}{\epsilon}
\]
extends smoothly to $\epsilon = 0$.

To compute $\Delta(1, V, 0)$, we consider the change of $(x^2 + z^2) / 2$ over one turn.
By \eqref{eq:strong:two}, its derivative is
\[
    \epsilon \, [x L(z, v) - x^2 - h z^2] + z \, (w_{\epsilon, 1}(x) - x) ,
\]
where $w_{\epsilon, 1}$ is the first coordinate of $w_\epsilon$.
To first order in $\epsilon$, the last term is a function of $x$ multiplied by $z = -x'$, so its integral over one turn is zero.
For $A = 1$, we have $v = V + \eta x z / 2$ along the unperturbed trajectory.
The integrals of $x z$ and $(x z)^3$ over one turn are zero, and the integral of $(x z)^2$ is $\pi / 4$.
Therefore
\[
    \Delta(1, V, 0) = \int_0^{2 \pi} [x L(z, v) - x^2 - h z^2] \dd \tau = -\pi V .
\]
Here the term $8 (1 + h) v$ in $L$ offsets the damping $-x^2 - h z^2$, and the term $-4 v^2$ contributes $-\pi V$.

Thus $\Delta$ and $V^+ - V$ are zero at $(A, V, \epsilon) = (1, 0, 0)$.
Their derivatives with respect to $V$ at this point are $-\pi$ and zero, and the derivative of $V^+ - V$ with respect to $A$ is $2 \pi \eta$, so the matrix of their derivatives with respect to $A$ and $V$ is invertible.
By the implicit function theorem, for every sufficiently small $\epsilon > 0$ the return map has a fixed point close to $(1, 0)$, i.e., there is a periodic orbit.

At this fixed point, the derivative of the return map has diagonal entries $1 + O(\epsilon)$ and off-diagonal entries $-\pi \epsilon + O(\epsilon^2)$ and $2 \pi \eta + O(\epsilon)$.
The discriminant of its characteristic polynomial is $-8 \pi^2 \eta \epsilon + O(\epsilon^2) < 0$.
Hence its eigenvalues are complex conjugates of each other, and the square of their absolute value is the determinant, which is less than one by \eqref{eq:family:det}.
It follows that the periodic orbit is attracting.
The actions and the best responses along it are in the interior of the boxes.

\paragraph{Three players: the game.}
The notation in this part is independent of the one above.
Each player chooses an action in $[-1, 1]$.
Let $D = \diag(a_1, a_2, a_3)$, $s = x_1 + x_2 + x_3$, and $J = \one \one^\top$.
Let $K$ be the matrix of the linear map that maps $x$ to the cross product $a \times x$, multiplied by a constant such that all entries of $K$ have absolute value less than $1 / 4$.
Then $K$ is skew-symmetric, and $K a = 0$.
For small constants $c, \epsilon > 0$, let
\[
    F(x) = (J + K) x + \epsilon^2 N(x) + x_1^5 e_1 + c \epsilon^4 x , \qquad
    N(x) = -x_1^2 s \, \one + x_1 s^2 e_1 ,
\]
and let $u_i(x) = -\int_0^{x_i} F_i(t, x_{-i}) \dd t$ be the utility of player $i$, so that $F = (-\nabla_i u_i)_i$.
These utilities are polynomials of degree at most six.

Differentiating, we obtain
\[
    \sym(D F(x)) = (1 - \epsilon^2 x_1^2) J + (\epsilon^2 s^2 + 5 x_1^4) \, e_1 e_1^\top + c \epsilon^4 I .
\]
Hence the game is strongly monotone.
In particular, every utility is strongly concave in the player's own action.
Since all off-diagonal entries of $J + K$ are at least $3 / 4$, all mixed derivatives $\partial^2 u_i / \partial x_i \partial x_j$ with $i \ne j$ are negative if $\epsilon$ is small.
The unique Nash equilibrium is $x = 0$, and it is locally attracting by \cref{thm:rosen}.

\paragraph{Three players: the dynamics.}
We write $x = \epsilon y$, $\delta = \epsilon^4$, and $H(y) = N(y) + y_1^5 e_1 + c y$, so that
\[
    F(\epsilon y) = \epsilon \, [(J + K) y + \delta H(y)] .
\]
Let $d = -(J + K) y$, and let $w_i$ be the difference between player $i$'s best response and her action, divided by $\epsilon$.
Since the diagonal entries of $J + K$ are one, her first-order condition is
\[
    w_i = d_i - \delta H_i(y + w_i e_i) .
\]
By the implicit function theorem, for $y$ in a given compact set and small $\delta$, the dynamics are
\begin{equation}\label{eq:strong:three}
    \dot y_i = a_i w_i = a_i [d_i - \delta H_i(y + d_i e_i)] + O(\delta^2) ,
\end{equation}
and the derivatives with respect to $y$ of the two sides also differ by $O(\delta^2)$.
Here all actions and best responses are in the interior of $[-1, 1]$ if $\epsilon$ is small.
The players' first-order conditions involve $H$ at three different profiles, and we will see that because of this, the function $N$ can push the trajectories away from the equilibrium.

First let $\delta = 0$.
In the coordinates $D^{-1/2} y$, the dynamics are linear with the matrix $-v v^\top - D^{1/2} K D^{1/2}$, where $v = D^{1/2} \one$.
The second term is skew-symmetric, and it maps $v$ to zero since $K a = 0$.
Hence the component in the direction $v$ decays at the rate $\|v\|^2 = \sum_i a_i$.
The orthogonal plane, which consists of the profiles with $\one^\top y = 0$, rotates with some period $T$.
We write the trajectories on this plane as
\[
    y = r Y(t) , \qquad d = r L(t) , \qquad Y^\top D^{-1} Y = 1 , \qquad L = -K Y = D^{-1} \dot Y ,
\]
and we denote the average over one period by $\langle \cdot \rangle$.

\paragraph{Three players: the change of the radius.}
Let $r$ now denote the distance of $D^{-1/2} y$ from the line spanned by $v$, i.e., the radius in the rotating plane, and let $h$ be its component in the direction $v / \|v\|$.
Then $r^2 + h^2 = y^\top D^{-1} y$.
By \eqref{eq:strong:three}, the derivative of $y^\top D^{-1} y / 2$ along a trajectory is
\[
    \sum_i y_i w_i = -(\one^\top y)^2 - \delta \sum_i y_i H_i(y + d_i e_i) + O(\delta^2) .
\]
Consider one turn of a trajectory that starts on the plane, i.e., with $h = 0$.
Then $\one^\top y$ stays of order $\delta$, so the first term contributes only $O(\delta^2)$, and we can evaluate the second term along the unperturbed trajectory.
On the plane, we have
\[
    N_1(y + d_1 e_1) = -y_1^2 d_1 - y_1 d_1^2 , \qquad
    N_i(y + d_i e_i) = -y_1^2 d_i \quad (i \ne 1) .
\]
Since $y^\top d = 0$ on the plane, it follows that
\[
    \sum_i y_i H_i(y + d_i e_i) = -y_1^2 d_1^2 + y_1 (y_1 + d_1)^5 + c \|y\|^2 .
\]
Hence in one turn, $r$ changes by $\delta p(r) + O(\delta^2)$ with
\[
    p(r) = T r (-c A + B r^2 - C r^4) , \qquad
    \begin{aligned}
        A & = \langle \|Y\|^2 \rangle , \\
        B & = \langle Y_1^2 L_1^2 \rangle , \\
        C & = \langle Y_1 (Y_1 + L_1)^5 \rangle .
    \end{aligned}
\]
The function $Y_1$ is sinusoidal, and it is not constant since the plane contains vectors with a nonzero first entry.
Moreover, $L_1 = \dot Y_1 / a_1$.
If $\alpha$ and $\beta$ are the amplitudes of $Y_1$ and $L_1$, then $B = \alpha^2 \beta^2 / 8$ and $C = 5 \alpha^2 (\alpha^2 + \beta^2)^2 / 16$.
Thus $A$, $B$, and $C$ are positive.

\paragraph{Three players: the periodic orbit.}
We choose $c < B^2 / (4 A C)$.
Then $p$ has two positive zeros.
Let $r_*$ be the larger one, so $p'(r_*) < 0$.
We consider the return map to the half-plane that consists of the profiles at a given angle of the rotation, with the coordinates $r > 0$ and $h$.
At $\delta = 0$, it maps $(r, h)$ to $(r, q h)$ with $q = \exp(-T \sum_i a_i) < 1$.

For small $\delta$, we first solve the fixed-point equation for $h$, which by the implicit function theorem has a solution $h = O(\delta)$ for each $r$ close to $r_*$.
Since the return map at $\delta = 0$ leaves $r$ unchanged for every $h$, the change of $r$ at this value of $h$ is still $\delta p(r) + O(\delta^2)$.
We divide it by $\delta$ and apply the implicit function theorem again.
Thus for every sufficiently small $\delta > 0$, there is a fixed point with $r$ close to $r_*$.
The derivative of the return map at this fixed point has the diagonal entries $1 + \delta p'(r_*) + O(\delta^2)$ and $q + O(\delta)$, and its off-diagonal entries are $O(\delta)$.
Its eigenvalues have the same expansions as the diagonal entries, so both are between zero and one for small $\delta$.
Hence there is an attracting periodic orbit, and the actions and best responses along it are in the interior.
\end{proof}

The second construction also gives examples with more players.
We can add players whose utilities are strongly concave and depend only on their own actions.
If we then add a sufficiently small multiple of $\sum_{j \ne i} x_j$ to $F_i$ for every player $i$, all mixed derivatives become negative.
The game remains strongly monotone, and the attracting periodic orbit persists since it is hyperbolic.

\subsection{Proof of Theorem~\ref{thm:cycle:strict}}\label{app:strict}

\begin{proof}
We prove the two parts separately.

\paragraph{Part~(i).}
We use the matrices $D$, $J$, and $K$, the functions $s$ and $N$, and the rotating plane from the construction for three players in \cref{app:thm:cycle:strong:proof}.
On a small cube centered at zero, let
\[
    F(x) = (J + K) x + N(x) + \eta \, (x_1^3, x_2^3, x_3^3)
\]
for a small constant $\eta > 0$, and define the utilities by integration as before.
They are polynomials of degree four, and
\[
    \sym(D F(x)) = (1 - x_1^2) J + s^2 e_1 e_1^\top + 3 \eta \diag(x_1^2, x_2^2, x_3^2) .
\]
On the segment between two different profiles, at least one coordinate varies, so the last matrix makes $\langle F(x) - F(x'), x - x' \rangle$ positive.
Hence the game is strictly monotone.
If the cube is sufficiently small, the utilities are uniformly strongly concave in the players' own actions, and all mixed derivatives $\partial^2 u_i / \partial x_i \partial x_j$ with $i \ne j$ are negative.
The unique Nash equilibrium is zero, and near it the best responses are in the interior of the cube.

We again write $x = \epsilon y$.
The dynamics are now of the form~\eqref{eq:strong:three} with $\delta = \epsilon^2$ and $H(y) = N(y) + \eta \, (y_1^3, y_2^3, y_3^3)$.
By the same calculation as before, if a trajectory of $y$ starts on the plane $s = 0$ at the radius one, then its radius changes by $\delta c_0 + O(\delta^2)$ in one turn, where
\[
    c_0 = T \Big[\langle Y_1^2 L_1^2 \rangle - \eta \sum_i \langle Y_i (Y_i + L_i)^3 \rangle\Big] .
\]
The first average is positive, so we can choose $\eta$ such that $c_0 > 0$.
In terms of $x$, a small radius $r$ thus increases by $c_0 r^3 + O(r^5)$.

It remains to find trajectories that stay close enough to the plane for more than one turn.
The linearization of the dynamics at zero has a pair of imaginary eigenvalues, whose eigenvectors span the plane $s = 0$, and the negative eigenvalue $-\sum_i a_i$.
By the center manifold theorem \cite[Section~5.1]{kuznetsov2004elements}, there is a two-dimensional surface through zero that is three times continuously differentiable, tangent to this plane, and invariant under the dynamics near zero.
Its distance from the plane is $O(r^3)$.
Indeed, since $F$ is odd, the vector field has no quadratic terms.
In one turn, the point in the plane therefore returns to its initial position up to $O(r^3)$, whereas a quadratic term in the distance from the plane would be multiplied by $e^{-T \sum_i a_i} < 1$, so this term is zero.
Changing the initial profile by $O(r^3)$ in the direction that decays changes the third-order terms only by $O(r^5)$.
Hence on the surface, the radius also increases by $c_0 r^3 + O(r^5)$ in one turn.
Thus trajectories that start on it arbitrarily close to zero leave a fixed neighborhood of zero, so the equilibrium is unstable.

\paragraph{Part~(ii): the game.}
In this part, we choose the game before the speeds.
The action sets are two copies of a small square in $\R^2$ centered at zero.
Let $J$ now be the rotation by $90$ degrees, let $t = (x + y) / 2$ and $z = x - y$, and let
\[
    M(t) = (1 + 4 \|t\|^2) I + t (J t)^\top + (J t) t^\top .
\]
The first player chooses $x$ to minimize
\[
    \frac12 z^\top M(t) z + k(\|y\|) \, x^\top J y + U(\|x\|) ,
\]
where $k$ and $U$ are functions that we choose below.
The second player minimizes the same expression with $x$ and $y$ exchanged.
Because of the first term, each player's best response is close to the other player's action.
The second term shifts it slightly in the tangential direction, i.e., orthogonally to this action.
Since $M(t)$ is not a multiple of the identity, this shift also has a small radial component, which points away from the equilibrium.
The last term pushes each player toward the equilibrium.

Let $d = U'$.
We choose $k$ and $d$ smooth such that at zero, both functions and all of their derivatives vanish, and such that for all $r > 0$,
\begin{equation}\label{eq:strict:radial}
    m(r) = \min \left\{d'(r), \frac{d(r)}{r}\right\} > 0 , \qquad
    m(r) \ge 4 r |k'(r)| .
\end{equation}
We claim that the game is then strictly monotone if the squares are sufficiently small.
Consider the quadratic form of the Jacobian of $F$ at $(x, y)$ in the direction $(u + v, u - v)$.
The three terms of the costs contribute to it as follows.
\begin{itemize}
    \item The first term is the same function for both players, so its contribution is the quadratic form of its Hessian. In this direction, $t$ changes by $u$ and $z$ by $2 v$. Since $M(t) \succeq (1 + 3 \|t\|^2) I$, the part that is quadratic in $v$ is at least $4 \|v\|^2$, and similarly, the part that is quadratic in $u$ is at least $3 \|z\|^2 \|u\|^2$. The mixed part is $O(\|t\| \|z\| \|u\| \|v\|)$. Hence for small squares, the contribution is at least $\|z\|^2 \|u\|^2 + 2 \|v\|^2$.
    \item The last terms contribute at least $m(\|x\|) \|u + v\|^2 + m(\|y\|) \|u - v\|^2$, which is at least $(m(\|x\|) + m(\|y\|)) (\|u\|^2 / 2 - \|v\|^2)$.
    \item Let $g(x) = k(\|x\|) J x$. The second terms contribute $(u + v)^\top [D g(y) + D g(x)^\top] (u - v)$. Since $J$ is skew-symmetric, the part that is quadratic in $u$ contains only the terms with $k'$, and by \eqref{eq:strict:radial} its absolute value is at most $(m(\|x\|) + m(\|y\|)) \|u\|^2 / 4$. The mixed part involves only the difference of $D g(x)$ and $D g(y)$. Since the first two derivatives of $g$ vanish at zero, for small squares it is at most a small constant times $\|z\| \|u\| \|v\|$, and the part that is quadratic in $v$ is at most a small constant times $\|v\|^2$.
\end{itemize}
Adding these bounds, we see that the quadratic form is nonnegative, and that it is positive if $(x, y) \ne (0, 0)$ and $(u, v) \ne (0, 0)$.
Integrating it along segments shows that the game is strictly monotone.

If $x = y = 0$, the Hessian of each player's cost in her own action is the identity.
Hence on small squares, the costs are uniformly strongly convex in the players' own actions.
The unique Nash equilibrium is zero, and all best responses that we use below are in the interior of the squares.

\paragraph{Part~(ii): the radial functions.}
Let $R_j = 2^{-4^j}$ and $\kappa_j = \exp(-1 / R_j)$ for $j \ge 1$.
For every large $j$, we want an attracting periodic orbit whose radius is a constant times $R_j$ up to small terms.
We choose $k$ close to $\kappa_j$ near this radius.
The second term of the cost then shifts the best response by an amount of order $\kappa_j R_j$ in the tangential direction and of order $\kappa_j R_j^3$ away from the equilibrium, so we need values of $d$ of order $\kappa_j R_j^3$.
Since \eqref{eq:strict:radial} allows $k$ to vary only where $d'$ is large enough, we let $k$ increase to about $\kappa_j$ at much smaller radii of order $R_j^3$.

Let $h$ and $H$ be smooth nondecreasing functions on $[0, \infty)$ that are equal to zero on $[0, 1 / 2]$ and to one on $[2, \infty)$, such that $H$ and $H'$ are positive on the support of $h'$.
We choose a constant $D > 0$ with
\[
    D \min \left\{H'(u), \frac{H(u)}{u}\right\} \ge 4 u h'(u) \qquad (u > 0) .
\]
Let $s_0 = (4 D)^{1/3}$, and let $f$ be a smooth nondecreasing function that is zero near zero, constant for large arguments, and equal to $3 s^5 / (4 s_0^2)$ for $s$ near $s_0$.
We define
\[
    \begin{aligned}
        k(r) & = \sum_{j \ge 1} \kappa_j h\left(\frac{r}{R_j^3}\right) , \\
        d(r) & = \exp\left(-\frac{1}{r^2}\right) + \sum_{j \ge 1} \kappa_j R_j^3 \left[D H\left(\frac{r}{R_j^3}\right) + f\left(\frac{r}{R_j}\right)\right]
    \end{aligned}
\]
for $r > 0$ and $k(0) = d(0) = 0$.
The derivatives of the $j$th terms of any given order are bounded by $\kappa_j$ times a fixed power of $1 / R_j$, which tends to zero faster than every power of $R_j$, and the $j$th terms are zero if $r$ is small compared with $R_j^3$.
Hence $k$ and $d$ are smooth, and all of their derivatives vanish at zero.
By the choice of $D$, the second inequality in \eqref{eq:strict:radial} holds term by term, and the first one holds because of the first term of $d$.

For $R = R_j$, $\kappa = \kappa_j$, and $s$ near $s_0$, we have
\begin{equation}\label{eq:strict:near}
    \frac{k(R s)}{\kappa} = 1 + o(R^N) , \qquad
    \frac{d(R s)}{\kappa R^3} = D + f(s) + o(R^N)
\end{equation}
for every $N$ as $j \to \infty$, and the same holds for all derivatives with respect to $s$.
Indeed, the terms with smaller indices are zero, since $R_{j - 1}^3 = R_j^{3/4}$ is much larger than $R_j$.
The terms with larger indices are negligible, since $\kappa_{j + 1}$ is much smaller than $\kappa_j$.

\paragraph{Part~(ii): the best responses near each radius.}
Let $x = R X$ and $y = R Y$, and let $R \, \mathcal B(Y)$ be the first player's best response to $R Y$.
By symmetry, the second player's best response to $R X$ is $R \, \mathcal B(X)$.
If only the first term of her cost were present, the first player's best response would be $R Y$, and the Hessian of her cost at this action would be $M(R Y)$.
We divide her first-order condition by $R$ and use \eqref{eq:strict:near}.
Then the implicit function theorem gives, for $\|Y\|$ close to $s_0$,
\begin{equation}\label{eq:strict:response}
    \mathcal B(Y) = Y - \kappa M(R Y)^{-1} \left[J Y + R^2 (D + f(\|Y\|)) \frac{Y}{\|Y\|}\right] + o(\kappa R^2) .
\end{equation}
The same holds for the first two derivatives with respect to $Y$.

\paragraph{Part~(ii): the periodic orbits.}
We now fix the speeds.
Let
\[
    Z = \frac{a_2 X + a_1 Y}{a_1 + a_2} , \qquad W = X - Y , \qquad c = \frac{2 a_1 a_2}{a_1 + a_2} .
\]
By \eqref{eq:strict:response}, $\dot Z = O(\kappa)$ and $\dot W = -(a_1 + a_2) W + O(\kappa)$.
Thus $W$ quickly becomes small, i.e., the two actions are close to each other, and then both move slowly.

We write $Z = s e$ with a unit vector $e$ at the angle $\theta$, and we let $w$ be the coordinates of $W$ in the basis $(e, J e)$.
The game is invariant under rotations as long as the best responses are in the interior, so the equations for $s$ and $w$ do not contain $\theta$.
They are of the form $\dot w = -(a_1 + a_2) w + O(\kappa)$ and $\dot s = O(\kappa)$, also after differentiating the error terms.
By the implicit function theorem, for every $s$ close to $s_0$ there is a value $w_*(s) = O(\kappa)$ for which $\dot w = 0$.
At this value, replacing $X$ and $Y$ by $Z$ in the terms of order $\kappa$ in \eqref{eq:strict:response} changes the best responses only by $O(\kappa^2)$.
Moreover,
\[
    e^\top M(R s e)^{-1} J e = -R^2 s^2 + O(R^4) .
\]
Hence for $w = w_*(s)$, we obtain
\[
    \dot s = c \kappa R^2 [s^3 - D - f(s) + o(1)] , \qquad
    \dot \theta = -c \kappa + O(\kappa R^2) ,
\]
where the first equation also holds after differentiation with respect to $s$.
The term $s^3$ is the radial component of the tangential shift.

By the choices of $s_0$ and $f$, the function $s^3 - D - f(s)$ is zero at $s_0$, and its derivative there is $-3 s_0^2 / 4$.
Thus for every large $j$, the expression in brackets has a zero close to $s_0$ with a negative derivative.
At this zero, $s$ and $w$ stay constant and $\theta$ changes at a nonzero rate, so we have found a periodic orbit.

Consider the linearization of the equations for $w$ and $s$ at this point.
Two of its eigenvalues are close to $-(a_1 + a_2)$.
By the formula for the Schur complement, its determinant is the determinant of the block for $w$, which is positive, multiplied by the derivative of $\dot s$ along $w = w_*(s)$, which is negative.
Hence the third eigenvalue is also negative, and the periodic orbit is attracting.
Since $R_j$ tends to zero, these orbits are arbitrarily close to the equilibrium.
The index $j$ from which on they exist can depend on the speeds, but the game does not.
\end{proof}

\subsection{Proof of Part (iii) of Theorem~\ref{thm:social}}\label{app:social}

\begin{proof}
We construct the game that we described in \cref{sec:failure:social}.
It suffices to consider three players, since we can add players with strictly concave quadratic utilities that depend only on their own actions, and subtract these utilities from the first player's utility so that the utilities still sum to zero.
Let $a_3$ be the largest of the three speeds, so $2 a_3 > a_1 + a_2$.

We define the game for small parameters $\delta$ and $\varepsilon$ and a parameter $\kappa \in (0, 1)$.
For $\varepsilon = 0$, the dynamics in suitable units conserve an energy, and we first compute to first order in $\varepsilon$ how this energy changes in one turn.
We then let $\delta$ tend to zero, which allows us to compute the sign of this change.
Finally, we choose $\kappa$ and show that there is an attracting periodic orbit.

\paragraph{The game.}
The action sets are $[-1, 1]$.
For small $\delta > 0$, let
\[
    A = \begin{pmatrix} 0 & 1 & \delta \\ -1 & 0 & -\delta \\ -\delta & \delta & 0 \end{pmatrix} .
\]
Let $\phi$ be an odd smooth function such that $\phi'$ is equal to one on $[0, \delta / 2]$, decreases to zero on $[\delta / 2, \delta]$, and is zero on $[\delta, \infty)$.
In particular, $|\phi| \le \delta$.
Let $q$ and $q_3$ be the even functions on $(-1, 1)$ with $q(0) = q_3(0) = 0$ and
\begin{equation}\label{eq:octagon:costs}
    q'(s) = \operatorname{sgn}(s) (1 - \phi'(s)) + \frac{\delta s}{1 - s^2} , \qquad
    q_3'(s) = \frac{\delta^2 s}{1 - s^2} .
\end{equation}
Thus $q'$ is small near zero, rises to almost one between $\delta / 2$ and $\delta$, and stays close to one until $s$ is close to one.
The two functions are smooth with $q'' \ge |\phi''| + \delta$ and $q_3'' \ge \delta^2$.
Close to the endpoints $\pm 1$, we will replace their second derivatives by smooth bounded functions with the same lower bounds, so that $q$ and $q_3$ are defined on all of $[-1, 1]$.

We write the action profile as $x = (x_1, x_2, y)$.
For $0 < \kappa < 1$ and small $\varepsilon > 0$, the utilities are
\[
    \begin{aligned}
        u_i & = \frac{x_i (A x)_i}{\varepsilon} - q(x_i) - \kappa y \phi(x_i) + \frac{q_3(y)}{2} \qquad (i = 1, 2) , \\
        u_3 & = \frac{y (A x)_3}{\varepsilon} - q_3(y) + \sum_{i = 1, 2} [q(x_i) + \kappa y \phi(x_i)] .
    \end{aligned}
\]
Since $A$ is skew-symmetric, they sum to zero.
For $|y| \le 1$, we have $q'' + \kappa y \phi'' \ge \delta$, so each utility is convex in the other players' actions and strongly concave in the player's own action.
The off-diagonal entries of the Jacobian of $F$ form a skew-symmetric matrix, so the game is also strongly monotone.
Hence zero is the unique equilibrium, and it is locally attracting by \cref{thm:rosen}.

\paragraph{The dynamics.}
Let $v = x / \varepsilon$, and measure time in units of $\varepsilon$, with a prime for the derivative with respect to this time.
Let $D = \diag(a_1, a_2, a_3)$ and $p = A v$.
As in \cref{sec:failure:social}, we write $P = p_1 = v_2 + \delta v_3$ and $Q = p_2 = -v_1 - \delta v_3$, so $p_3 = \delta (P + Q)$.
Let $B_1 = B_2$ be the inverse function of $q'$ and $B_3$ that of $q_3'$, both defined by \eqref{eq:octagon:costs} on all of $(-1, 1)$, and let $b_i = B_i(p_i)$.
The players' best responses $b_i^\varepsilon$ solve the first-order conditions
\[
    q'(b_i^\varepsilon) = p_i - \kappa \varepsilon v_3 \phi'(b_i^\varepsilon) \quad (i = 1, 2) , \qquad
    q_3'(b_3^\varepsilon) = p_3 + \kappa [\phi(\varepsilon v_1) + \phi(\varepsilon v_2)] .
\]
Since the costs are strongly convex, the implicit function theorem gives
\begin{equation}\label{eq:octagon:responses}
    b_i^\varepsilon = b_i + \varepsilon B_i'(p_i) \zeta_i + O(\varepsilon^2) , \qquad
    \zeta_1 = -\kappa v_3 \phi'(b_1) , \quad
    \zeta_2 = -\kappa v_3 \phi'(b_2) , \quad
    \zeta_3 = \kappa (v_1 + v_2)
\end{equation}
uniformly for $v$ in compact sets, also after differentiation with respect to $v$.
The dynamics are $v' = D (b^\varepsilon - \varepsilon v)$.
The first-order conditions are odd, and hence so is this vector field.

First let $\varepsilon = 0$, i.e., $v' = D b$.
Let $J_i(r) = \int_0^r B_i(s) \dd s$ and
\[
    \mathcal H(P, Q) = a_1 J_1(P) + a_2 J_2(Q) + a_3 J_3(\delta (P + Q)) .
\]
Then $P' = \partial \mathcal H / \partial Q$ and $Q' = -\partial \mathcal H / \partial P$, so the energy $\mathcal H$ stays constant.
It is smooth, even, and strictly convex, it is zero at the origin, and it tends to infinity as $(P, Q)$ does.
Hence for every $E > 0$, the set of points with $\mathcal H = E$ is a closed curve around the origin, and $(P, Q)$ moves around it clockwise with some period $T_\delta(E)$.
After half a period, $P$ and $Q$ change their signs, so the integral of $v_3' = a_3 b_3$ over a whole period is zero.
Since $P$, $Q$, and $v_3$ determine $v$, all trajectories of $v$ with $\mathcal H > 0$ are periodic.

For a fixed $\delta$ and all levels $E$ in a compact interval, the numbers $p_i$ are bounded, so the numbers $b_i$ stay in a compact subset of $(-1, 1)$.
We change $q$ and $q_3$ near the endpoints as described above, outside a slightly larger compact set.
Then the formulas above remain valid near all of these trajectories if $\varepsilon$ is small, and all actions and best responses there are in the interior of $[-1, 1]$.

\paragraph{The change of the energy.}
Consider a trajectory for small $\varepsilon > 0$ that starts at the level $E$, and follow it for one turn.
We claim that $\mathcal H$ changes by $\varepsilon \Delta_\delta(E) + O(\varepsilon^2)$, where
\[
    \begin{aligned}
        \Delta_\delta(E) & = -N_\delta(E) + \kappa I_\delta(E) , \qquad
        N_\delta(E) = \oint \sum_i a_i^2 p_i b_i \dd \tau , \\
        I_\delta(E) & = a_3 \oint b_3 \big\{a_1 [b_1 - \phi(b_1)] + a_2 [b_2 - \phi(b_2)]\big\} \dd \tau ,
    \end{aligned}
\]
and the integrals are over one period of the unperturbed trajectory.
In particular, this change does not depend on the initial value of $v_3$ to first order.

The gradient of $\mathcal H$ with respect to $v$ is $A^\top D b = -A D b$, and on the unperturbed trajectory $A D b$ is equal to $p'$.
Since $A$ is skew-symmetric, $(D b)^\top A D b = 0$.
Hence by \eqref{eq:octagon:responses},
\[
    \mathcal H'
    = \varepsilon \sum_i a_i p_i' (v_i - B_i'(p_i) \zeta_i) + O(\varepsilon^2)
    = \varepsilon \sum_i a_i (p_i' v_i - b_i' \zeta_i) + O(\varepsilon^2) .
\]
We integrate this over one turn by parts.
Since $v_i' = a_i b_i$, the terms with $p_i' v_i$ give $-N_\delta(E)$.
Since $b_i' \phi'(b_i)$ is the derivative of $\phi(b_i)$, the terms with $b_i' \zeta_i$ give $\kappa I_\delta(E)$.
The time of one turn also changes with $\varepsilon$, but this has no effect to first order, since $\mathcal H$ is constant along the unperturbed trajectory.

\paragraph{The limit for small $\delta$.}
Let $\mathcal A(E)$ be the area of the octagon in \cref{fig:octagon}.
We claim that as $\delta$ tends to zero,
\begin{equation}\label{eq:octagon:limits}
    T_\delta(E) \to \mathcal A'(E) , \qquad
    N_\delta(E) \to (a_1 + a_2) \, \mathcal A(E) , \qquad
    I_\delta(E) \to 8 a_3 \left(1 + \frac{E}{a_1 + a_2}\right) ,
\end{equation}
uniformly for $E$ in compact subsets of $(0, \infty)$.

By \eqref{eq:octagon:costs}, $B_1(r)$ tends to zero if $|r| < 1$ and to $\operatorname{sgn}(r)$ if $|r| > 1$, and $B_3(\delta r)$ tends to $\operatorname{sgn}(r)$ if $r \ne 0$.
Hence $\mathcal H$ converges to $a_1 [|P| - 1]_+ + a_2 [|Q| - 1]_+$, uniformly on compact sets, and its level sets converge to octagons.
More precisely, we describe each level set by its radius as a function of the polar angle.
By convexity of $\mathcal H$, these radii are bounded for $E$ in a compact interval and small $\delta$, and they converge, also if $E$ varies with $\delta$ and converges.
Moreover, the angular velocity is at least $E / (P^2 + Q^2)$ in absolute value, again by convexity.
For all but finitely many angles, the numbers $b_i$ and the angular velocity converge, since the functions $B_i$ are monotone.
Thus the integrals in \eqref{eq:octagon:limits} converge by dominated convergence, also if $E$ varies with $\delta$, and hence the convergence is uniform.

It remains to compute the limits.
On the octagon, $Q' = -a_1 b_1$, $P' = a_2 b_2$, and $p_3 = 0$.
The two vertical and the two horizontal sides have length two and are traversed at the speeds $a_1$ and $a_2$, respectively, and each of the four slanted sides takes time $E / (a_1 a_2)$.
This gives the period $4 / a_1 + 4 / a_2 + 4 E / (a_1 a_2) = \mathcal A'(E)$.
The limit of $N_\delta(E)$ is
\[
    -a_1 \oint P \dd Q + a_2 \oint Q \dd P = (a_1 + a_2) \, \mathcal A(E) .
\]
Finally, since $|\phi| \le \delta$, the limit of $I_\delta(E)$ is
\[
    a_3 \oint \operatorname{sgn}(P + Q) (\dd P - \dd Q) = 8 a_3 u , \qquad
    u = 1 + \frac{E}{a_1 + a_2} .
\]
Indeed, the line $P + Q = 0$ crosses the octagon at the points $\pm(u, -u)$, and on each of the two parts between them, $P - Q$ changes by $4 u$ in the direction given by the sign of $P + Q$.

\paragraph{Choosing the parameters.}
Let $T_0$, $N_0$, and $I_0$ be the limits in \eqref{eq:octagon:limits}.
Let $\Theta_\delta = N_\delta / I_\delta$ and $\Theta_0 = N_0 / I_0$.
For small $E > 0$, we have
\begin{equation}\label{eq:octagon:ratio}
    0 < \Theta_0(E) < 1 , \qquad
    0 < I_0(E) \, \Theta_0'(E) < (a_1 + a_2 + a_3) \, T_0(E) .
\end{equation}
Indeed, $\Theta_0(E)$ tends to $(a_1 + a_2) / (2 a_3) < 1$ as $E$ tends to zero.
Moreover,
\[
    I_0(E) \, \Theta_0'(E) = (a_1 + a_2) \left[\mathcal A'(E) - \frac{\mathcal A(E)}{a_1 + a_2 + E}\right] .
\]
The expression in brackets is less than $\mathcal A'(E) = T_0(E)$, and it is positive for small $E$, since $\mathcal A(0) = 4$ and $\mathcal A'(0) = 4 / a_1 + 4 / a_2$.

We consider a short interval of levels that satisfy \eqref{eq:octagon:ratio}.
If the interval is sufficiently short, the second inequality remains true on all of it if we replace $\Theta_0'(E)$ by the difference quotient of $\Theta_0$ between the endpoints of the interval.
By \eqref{eq:octagon:limits}, for all sufficiently small $\delta$ the inequalities then also hold for $T_\delta$, $I_\delta$, and $\Theta_\delta$, with the difference quotient of $\Theta_\delta$ in place of the derivative.
We now fix such a $\delta$.
By the mean value theorem, there is a level $E_*$ in the interval at which $\Theta_\delta'(E_*)$ is equal to this difference quotient.
We choose $\kappa = \Theta_\delta(E_*)$.
Since $\Delta_\delta = I_\delta (\kappa - \Theta_\delta)$, it follows that
\begin{equation}\label{eq:octagon:kappa}
    \Delta_\delta(E_*) = 0 , \qquad
    -(a_1 + a_2 + a_3) \, T_\delta(E_*) < \Delta_\delta'(E_*) < 0 .
\end{equation}
In this argument, we did not need the convergence of the derivatives in \eqref{eq:octagon:limits}.

\paragraph{The periodic orbit.}
We consider profiles with $Q = 0$ and $P > 0$, which we describe by the coordinates $(E, v_3)$ with $E = \mathcal H(P, Q)$.
We follow the trajectory from such a profile for about half a turn until it reaches a point with $Q = 0$ and $P < 0$, and then we change the signs of all coordinates.
This defines a smooth map of $(E, v_3)$.
Since the vector field is odd, a fixed point of this map gives a periodic orbit.

For $\varepsilon = 0$, the map is $(E, v_3) \mapsto (E, -v_3 - c(E))$, where $c(E)$ is the change of $v_3$ in half a turn.
For small $\varepsilon$ and $E$ close to $E_*$, we can therefore solve the fixed-point equation for $v_3$ by the implicit function theorem, and the solution is close to $-c(E) / 2$.
The unperturbed trajectory that starts with $v_3 = -c(E) / 2$ changes its sign after half a period.
Hence by symmetry, the energy changes by $\varepsilon \Delta_\delta(E) / 2 + O(\varepsilon^2)$ in this half turn.
We divide this change by $\varepsilon$.
By \eqref{eq:octagon:kappa} and the implicit function theorem, for every small $\varepsilon > 0$ there is a level close to $E_*$ for which it is zero.
This gives a periodic orbit.

To show that it is attracting, we consider the return map for a full turn, whose derivative at the periodic orbit is $I + \varepsilon S + O(\varepsilon^2)$ for some matrix $S$.
Since the first-order change of the energy in a full turn is $\Delta_\delta(E)$ and does not depend on $v_3$, the first row of $S$ is $(\Delta_\delta'(E_*), 0)$.
In our units, the divergence of the vector field is $-\varepsilon (a_1 + a_2 + a_3)$, so by \eqref{eq:family:det}, the trace of $S$ is $-(a_1 + a_2 + a_3) \, T_\delta(E_*)$.
Hence the eigenvalues of $S$ are
\[
    \Delta_\delta'(E_*) \qquad \text{and} \qquad
    -(a_1 + a_2 + a_3) \, T_\delta(E_*) - \Delta_\delta'(E_*) ,
\]
and both are negative by \eqref{eq:octagon:kappa}.
Therefore the Floquet multipliers have absolute value less than one for small $\varepsilon > 0$, and the periodic orbit is attracting.
\end{proof}

The utilities in this example can also be polynomials.
To see this, we approximate the second derivatives of $q$, $q_3$, and $\phi$ by polynomials and integrate twice, and we use the same approximations in all utilities, so that they still sum to zero.
If the approximations are sufficiently close, the utilities keep the properties above, and the attracting periodic orbit persists since it is hyperbolic.

\section{Return Maps}\label{app:return}

This section contains the proofs for \cref{sec:failure:return}.

\subsection{Proof of Theorem~\ref{thm:cycle:contest}}\label{app:thm:cycle:contest:proof}

\begin{proof}
We first study three equations that describe the efforts of the players $A$, $B$, and $D$ from \cref{sec:failure:effort}, and we show that they have an attracting periodic orbit.
We then construct a contest in which the efforts of these players follow these equations.
We change the unit of time such that $A$, $B$, and $D$ have the speeds $1$, $b$, and $d$.
Then $b$ and $d$ are in $[1 / R, R]$, and all estimates below hold uniformly for such $b$ and $d$.

\paragraph{The equations.}
The construction has three parameters.
We first choose $\epsilon > 0$ sufficiently small, then $K > 1$ sufficiently large, and finally $M > 1$ sufficiently large.
Each choice can depend on $R$ and on the previous choices, but not on $b$ and $d$, and the same holds for all constants below.
Let $\rho = 1 / 4$, and let $\chi$ be a smooth nondecreasing function that is zero on $(-\infty, 0]$ and one on $[1, \infty)$.
We define three functions $F$, $G$, and $H$ by
\[
    \begin{aligned}
        F(z) & = -1 + \left(1 + \frac1\epsilon\right) \chi\left(\frac{-z - \epsilon}{\epsilon^2}\right) , \\
        G(0) & = 0 , \qquad G'(z) = 1 + (K^2 - 1) \, \chi(K^2 z) , \\
        H(z) & = \begin{cases} z & \text{if } z \le 0 , \\ M z & \text{if } z \ge 0 . \end{cases}
    \end{aligned}
\]
Thus $F$ decreases from $1 / \epsilon$ to $-1$ in the short interval $[-\epsilon - \epsilon^2, -\epsilon]$ and is constant on both sides of it.
The functions $G$ and $H$ are increasing and convex, and both are the identity below zero.
Above zero, $H$ has the slope $M$, and $K^2 z - 1 \le G(z) \le K^2 z$.
At the end, we will also make $H$ smooth.

Let $U$, $W$, and $Y$ be the differences between the efforts of $A$, $B$, and $D$ and certain reference levels, in suitable units.
We write $X = H^{-1}(U)$, $P = G^{-1}(W)$, and $T = Y + P$, and we consider the equations
\begin{equation}\label{eq:cycle:system}
    \dot U = H(T) - U , \qquad
    \dot W = b \left[G\left(\rho \left(X + \frac YK\right)\right) - W\right] , \qquad
    \dot Y = d \left[F\left(X + \frac PK\right) - Y\right] .
\end{equation}
Here $X$ and $P$ are the corresponding differences for the impacts of $A$ and $B$, and the impact function of $D$ is linear.
The right-hand sides are Lipschitz continuous.

We consider the times at which $U$ falls to zero, i.e., $U = 0$ and $T < 0$.
At these times, $(Y, W)$ determines the profile, and we show that the return map in these coordinates is close to the constant map with the value
\begin{equation}\label{eq:cycle:point}
    \left(-1, -\frac \rho K\right) .
\end{equation}
We call this value the reference point, and we follow the trajectories that start close to it.

\paragraph{Phase 1: the effort of $A$ is low.}
As long as $T \le 0$ and $U \le 0$, we have $X = U$ and $\dot X = T - X$.
We first drop the terms $Y / K$ and $P / K$.
As long as $X$ and $W$ are not positive, the equations are then
\[
    \dot X = Y + W - X , \qquad \dot W = b (\rho X - W) , \qquad \dot Y = d (F(X) - Y) ,
\]
and we start at $(X, W, Y) = (0, 0, -1)$.
Let $X_*$, $W_*$, and $Y_*$ be the values at the first time at which $T = Y + W$ is zero.
We claim that
\[
    X_* = -\left(1 + \frac{1}{2 d}\right) \epsilon + O(\epsilon^2) , \qquad
    Y_* = -W_* = \left(\frac12 + \frac1d + \frac{1}{3 d^2}\right) b \rho \, \epsilon^2 + O(\epsilon^3) .
\]

Until $X$ reaches $-\epsilon$, we have $F(X) = -1$ and hence $Y = -1$, so $X = -t + O(t^2)$ and $W = -b \rho t^2 / 2 + O(t^3)$.
Then $X$ passes through the interval in which $F$ increases to $1 / \epsilon$.
This takes time $O(\epsilon^2)$, so $Y$ changes only by $O(\epsilon)$ in the meantime.
After this, $Y$ increases quickly.
When another time $\epsilon r / d$ with $0 \le r \le 5 / 4$ has passed, we have
\[
    Y = -1 + r + O(\epsilon) , \qquad W = O(\epsilon^2) , \qquad
    X = \epsilon \left(-1 - \frac{r - r^2 / 2}{d}\right) + O(\epsilon^2) .
\]
During this time $F(X)$ stays equal to $1 / \epsilon$, since $X$ first decreases and then stays below $-\epsilon - \epsilon^2$ by the formula for $X$.
Hence $T$ reaches zero at $r = 1 + O(\epsilon)$, which gives the formula for $X_*$.
Integrating the leading term of $\dot W$ gives the formula for $W_*$.

For large $K$, the additional terms are small.
Moreover, $X + Y / K$ stays negative until $T$ reaches zero, since $Y$ is negative at the beginning and $X$ is bounded away from zero later.
Hence $W$ also stays negative, and the equations differ from the ones above only by terms of order $1 / K$.
It follows that for sufficiently large $K$ and for all starting points in a small ball around the reference point, we have
\begin{equation}\label{eq:cycle:crossing}
    \frac{2 \epsilon}{5 d} < -X_* - \epsilon < \frac{3 \epsilon}{5 d} , \qquad
    c \epsilon^2 < Y_* = -W_* < C \epsilon^2
\end{equation}
with constants $c, C > 0$ that depend only on $R$.
We can use the same ball for all $b$ and $d$.
At the time at which $T$ is zero, the profile depends smoothly on the starting point.

\paragraph{Phase 2: the effort of $A$ rises quickly.}
Now $T$ becomes positive, and the first equation contains the large factor $M$.
Let $t_*$ be the time at which $T = 0$.
We use the faster time $\theta = \sqrt M (t - t_*)$, with a prime for the derivative with respect to it, and we let $\Omega = \sqrt M \, T$.
As long as $U \le 0$, $T \ge 0$, and $W < 0$, the equations are
\[
    \begin{aligned}
        X' & = \Omega - \frac{X}{\sqrt M} , \\
        \Omega' & = d \left[F\left(X + \frac WK\right) - Y\right] + b \left[G\left(\rho \left(X + \frac YK\right)\right) - W\right] , \\
        Y' & = \frac{d}{\sqrt M} \left[F\left(X + \frac WK\right) - Y\right] , \qquad W = \frac{\Omega}{\sqrt M} - Y .
    \end{aligned}
\]
For a given $K$, they extend smoothly to $1 / \sqrt M = 0$.
In this limit, $Y$ and $W$ remain at $Y_*$ and $-Y_*$, and $X'' = L(X)$ with
\[
    L(z) = d \left[F\left(z - \frac{Y_*}{K}\right) - Y_*\right] + b \left[G\left(\rho \left(z + \frac{Y_*}{K}\right)\right) + Y_*\right] .
\]
Since we start at $X = X_*$ and $\Omega = 0$, we obtain
\[
    \frac{\Omega^2}{2} = \int_{X_*}^X L(z) \dd z .
\]
On the interval $[X_*, -\epsilon - \epsilon^2]$, the function $F$ in $L$ is equal to $1 / \epsilon$, so $L \ge d / (2 \epsilon)$ for small $\epsilon$.
By \eqref{eq:cycle:crossing}, this interval has length at least $\epsilon / (4 d)$, so the integral over it is at least $1 / 8$.
On the rest of $[X_*, 0]$, we have $L \ge -2 (b + d)$, so the integral over this part is at least $-O(\epsilon)$.
Hence $\Omega$ stays positive, and $X$ reaches zero after a bounded time $\theta$.

By continuous dependence on the parameters, the same is true for all sufficiently large $M$.
When $U$ reaches zero, $T$ is positive and of order $1 / \sqrt M$, and $W$ is still negative.
As $M$ tends to infinity, the values of $Y$ and $W$ at this time converge to $Y_*$ and $-Y_*$, together with their derivatives with respect to the starting point.

\paragraph{Phase 3: the optimal effort of $A$ stays high for a while.}
We now measure time from the moment at which $U$ reaches zero.
As long as $U \ge 0$, we have $X = U / M$ and
\[
    \dot X = \max\{T, 0\} + \frac{\min\{T, 0\}}{M} - X .
\]
We first consider the limit $1 / M = 0$, in which this phase starts with $X = 0$, $Y = y$, and $W = -y$ for some $y$ between $c \epsilon^2$ and $C \epsilon^2$ by \eqref{eq:cycle:crossing}.

We first show that $D$'s optimal effort is at its lower level, i.e., that $F = -1$, throughout this phase.
Since $X \ge 0$ and $Y \ge -1$, the optimal value of $W$ is always at least $G(-\rho / K) = -\rho / K$.
Hence $W \ge -1$ and $P \ge -1$, so $X + P / K \ge -1 / K > -\epsilon$.
It follows that $Y = -1 + (1 + y) e^{-d t}$.
Moreover, since $W$ moves toward $G(\rho (X + Y / K))$ and $X$ toward at most $\max\{T, 0\}$, the suprema of $X$ and of the positive part $P_+$ satisfy
\[
    \sup P_+ \le \rho \left(\sup X + \frac{C \epsilon^2}{K}\right) , \qquad
    \sup X \le C \epsilon^2 + \sup P_+ .
\]
Hence both are $O(\epsilon^2)$, independently of $K$ and $M$.

Next, we show that $T$ is positive at first.
As long as $W \le 0$, we have
\[
    \dot T = -d (1 + Y) + b \left[G\left(\rho \left(X + \frac YK\right)\right) - W\right] , \qquad
    G\left(\rho \left(X + \frac YK\right)\right) \ge K \rho Y - 1 .
\]
This is where the term $Y / K$ in the second equation of~\eqref{eq:cycle:system} matters.
Let $t_1 > 0$ be a time such that $Y \ge c \epsilon^2 / 2$ until $t_1$.
Then for large $K$, $T$ increases on $[0, t_1]$ as long as $W \le 0$, and once $W$ is positive, so are $P$ and $T = Y + P$.
Moreover, $W(t_1)$ is at least a positive constant times $K$.

After $t_1$, the sign of $T$ changes exactly once.
To see this, let $t_2 > t_1$ be a time with $Y(t_2) < -1 / 2$.
If $K$ is large, $W$ stays larger than one on $[t_1, t_2]$, since its optimal value is at least $-\rho / K$.
Hence $G'(P) = K^2$ and
\[
    \dot P \le b \rho \left(X + \frac{C \epsilon^2}{K}\right) = O(\epsilon^2) .
\]
Thus $\dot T < -d / 4$ as long as $Y \ge -1 / 2$, and $T < -1 / 4$ once $Y \le -1 / 2$.
Moreover, $X(t_2)$ is bounded below by a positive constant, since $X$ becomes positive and can then decrease at most exponentially.

If $M$ is finite but sufficiently large, the same inequalities hold with slightly smaller margins.
In particular, $T$ is positive at the start of the phase and increases as long as $W$ is negative, so $X$ is positive until $t_2$.
Since $T$ crosses zero only once and with a derivative of at most $-d / 4$, the derivatives of the profile at time $t_2$ with respect to the starting point are bounded uniformly in $M$.

\paragraph{Phase 4: the effort of $A$ falls to its reference level.}
After $t_2$, we have $T < -1 / 4$ as long as $U \ge 0$, so $\dot X = -X + T / M$.
Hence $X \le X(t_2) e^{-(t - t_2)}$, and since $|T|$ is also bounded above, $X$ and $U$ reach zero after a time $\log M + O(1)$.
During this long time, $Y$ converges to $-1$ exponentially, and since $X$ tends to zero, $W$ converges to $G(-\rho / K) = -\rho / K$.
Thus as $M$ tends to infinity, the values of $(Y, W)$ at the time at which $U$ falls to zero converge to \eqref{eq:cycle:point}, uniformly over the starting points.

\paragraph{The return map is a contraction.}
To show that the periodic orbit is attracting, we also need the derivative of the return map.
Let $\Delta X$, $\Delta Y$, and $\Delta W$ be the derivatives of $X$, $Y$, and $W$ with respect to the starting point in some direction, at a given time, and let $r = t - t_2$.
In Phase~4, the linearized equations give
\[
    \begin{aligned}
        |\Delta Y(r)| & \le C_K e^{-d r} , \\
        |\Delta X(r)| & \le C_K e^{-r} + \frac1M \int_0^r e^{u - r} \big(|\Delta Y(u)| + |\Delta W(u)|\big) \dd u , \\
        |\Delta W(r)| & \le C_K e^{-b r} + C_K \int_0^r e^{b (u - r)} \big(|\Delta X(u)| + |\Delta Y(u)|\big) \dd u ,
    \end{aligned}
\]
where the constant $C_K$ depends on $\epsilon$ and $K$ but not on $M$.
Let $0 < \gamma < \min\{1, b, d\}$.
We multiply these inequalities by $e^{\gamma r}$ and take suprema.
Because of the factor $1 / M$, it follows for large $M$ that all three derivatives are at most a constant times $e^{-\gamma r}$, where the constant does not depend on $M$.
The second inequality then gives $|\Delta X(r)| = O(e^{-r} + e^{-\gamma r} / M)$.
At the time of the return, $e^{-r}$ is of order $1 / M$.
Hence $\Delta X = O(1 / M)$, whereas $|\dot X| \ge 1 / (4 M)$, so the derivative of the return time is bounded.
Since $\Delta Y$, $\Delta W$, $\dot Y$, and $\dot W$ at this time tend to zero as $M$ tends to infinity, the derivative of the return map also tends to zero.

Thus if $M$ is sufficiently large, the return map is a contraction that maps a small closed ball around the reference point into its interior.
Its fixed point gives a periodic orbit, and this orbit is attracting.

\paragraph{A smooth version of $H$.}
We now fix $\epsilon$, $K$, and $M$, and we replace $H$ by smooth increasing convex functions with $H(0) = 0$ and slopes in $[1, M]$ that are equal to $z$ or $M z$ up to a constant outside a small neighborhood of zero.
As the neighborhood shrinks, the vector field converges uniformly on compact sets.
Its derivatives stay bounded, and they converge except close to the surfaces $U = 0$ and $T = 0$.
Since the trajectories cross these two surfaces at different times and with nonzero velocity, the time that they spend close to them tends to zero.
Hence the return map and its derivative also converge uniformly for $b, d \in [1 / R, R]$ and for starting points in the ball.
We fix a smooth function $H$ for which the return map is still a contraction for all of these $b$ and $d$.

\paragraph{A contest with these dynamics.}
It remains to construct the contest.
Let $A$, $B$, and $D$ have the reference impacts $\bar x_A = 1$, $\bar x_B = 1 / (2 K)$, and $\bar x_D = 1 / (4 K)$.
If there are other players, we choose distinct positive reference impacts for them whose sum is less than $1 / (8 K)$.
For each player $i$, let $\bar s_i$ be the sum of the reference impacts of all other players.
The reference impacts are not an equilibrium.

For a small constant $\ell > 0$, which we choose last, we want the players to have the best responses
\begin{equation}\label{eq:cycle:responses}
    \begin{aligned}
        b_A(s) & = 1 + K (s - \bar s_A) , \qquad &
        b_B(s) & = \bar x_B + \frac{\rho (s - \bar s_B)}{K} , \\
        b_D(s) & = \bar x_D + \frac{\ell}{K} \, F\left(\frac{s - \bar s_D}{\ell}\right) , \qquad &
        b_j(s) & = \bar x_j \quad \text{for all other players } j ,
    \end{aligned}
\end{equation}
where $s$ is the total impact of the other players and varies in a compact interval that contains all values along the trajectories above.
Let the inverse impact functions be $g_i = \lambda_i \widetilde g_i$ for constants $\lambda_i > 0$ that we choose below, where
\[
    \begin{aligned}
        \widetilde g_A(x) & = \ell \left[H\left(\frac{x - 1}{\ell}\right) - H\left(-\frac1\ell\right)\right] , \\
        \widetilde g_B(x) & = \frac{\ell}{K} \left[G\left(\frac{K (x - \bar x_B)}{\ell}\right) - G\left(-\frac{K \bar x_B}{\ell}\right)\right] ,
    \end{aligned}
\]
and $\widetilde g_i(x) = x$ for all other players.
Since $G$ and $H$ are convex, the impact functions are concave, and they are linear for all players except $A$ and $B$.
We write
\[
    x_A = 1 + \ell X , \qquad x_B = \bar x_B + \frac{\ell P}{K} , \qquad x_D = \bar x_D + \frac{\ell Y}{K} .
\]
If all other players have their reference impacts, a direct calculation shows that \eqref{eq:cycle:responses} and the dynamics~\eqref{eq:effort} give exactly the equations~\eqref{eq:cycle:system} for $U = H(X)$, $W = G(P)$, and $Y$.
The best responses of the other players are constant near the periodic orbit, so their efforts converge exponentially to their reference levels.
Hence the orbit is attracting in the whole contest.

The equations~\eqref{eq:cycle:system} also have an equilibrium.
At an equilibrium, $X = Y + P$, $P = \rho (X + Y / K)$, and $Y = F(X + P / K)$.
The first two equations give $Y = (1 - \rho) X / (1 + \rho / K)$.
The third equation then has a solution between $X = -2 \epsilon$ and $X = 0$ by the intermediate value theorem.
We choose the intervals for $s$ such that they also contain the values at this equilibrium.
If $\ell$ is small, then all impacts and best responses are positive, and the shares that different players have at their best responses are in disjoint intervals.

\paragraph{A common value function.}
We now find a single value function $V$ and constants $\lambda_i > 0$ for which \eqref{eq:cycle:responses} are the best responses.
Player $i$'s first-order condition is
\begin{equation}\label{eq:cycle:value}
    V'(p(s)) = \lambda_i \, \widetilde g_i'(b_i(s)) \, \frac{(s + b_i(s))^2}{s} , \qquad
    p(s) = \frac{b_i(s)}{s + b_i(s)} .
\end{equation}
Let $k_i = b_i'(s)$.
We claim that for all players and all relevant $s$,
\begin{equation}\label{eq:cycle:slopes}
    k_i < \frac{b_i(s)}{s} < 1 + 2 k_i .
\end{equation}
Since these inequalities are strict and $\ell$ is small, it suffices to check them at the reference impacts, i.e., for $s = \bar s_i$.
For $A$, the ratio $b_i(s) / s$ is between $8 K / 7$ and $4 K / 3$, and the slope is $K$.
For $B$, the ratio is close to $1 / (2 K)$, and the slope is $1 / (4 K)$.
For $D$, the ratio is small and positive, and the slope is between $-\sup |F'| / K$ and zero, so it is larger than $-1 / 4$ if $K$ is sufficiently large.
For all other players, the slope is zero and the ratio is between zero and one.

The first inequality in \eqref{eq:cycle:slopes} means that $p(s)$ is strictly decreasing.
The second one means that $(s + b_i(s))^2 / s$ is strictly increasing.
Moreover, $\widetilde g_i'(b_i(s))$ is nondecreasing in $s$, since $\widetilde g_i$ is linear for all players except $A$ and $B$, whose best responses are increasing.
Hence if we divide the right-hand side of \eqref{eq:cycle:value} by $\lambda_i$, it defines a smooth, positive, and strictly decreasing function $m_i(p)$ on the interval of player $i$'s shares.
These intervals are disjoint for different players.
After shrinking them slightly, we can choose a smooth positive function on $[0, 1]$ that is equal to $-(\log m_i)'$ on the interval of each player $i$.
Let $V$ be the function with $V(0) = 0$ and $V'(0) = 1$ for which $-(\log V')'$ is this function.
It is smooth, strictly increasing, and strictly concave.
On the interval of player $i$, the quotient $V' / m_i$ is a positive constant, and we let $\lambda_i$ be this constant.
Then \eqref{eq:cycle:value} holds, and since each player's utility is strictly concave in her own impact, \eqref{eq:cycle:responses} are the unique best responses.

\paragraph{The equilibrium.}
The Nash equilibrium is unique by the argument after \eqref{eq:ainv:MC}.
To show that it is locally attracting, we linearize the dynamics there.
In terms of the impacts, the linearization is
\[
    \dot z_i = a_i \Big[k_i \sum_{j \ne i} z_j - z_i\Big] ,
\]
since replacing efforts by impacts has no effect to first order at an equilibrium.
Suppose that it has an eigenvalue $\mu$ with a nonnegative real part.
The equation for an eigenvector $z$ is $(1 + k_i + \mu / a_i) z_i = k_i \sum_j z_j$, and $1 + k_i > 0$ by \eqref{eq:cycle:slopes}, so $\sum_j z_j \ne 0$.
Dividing by the factor on the left side and adding over the players, we get
\[
    1 = \sum_i \frac{k_i}{1 + k_i + \mu / a_i} .
\]
If $k_i \le 0$, the real part of the $i$th term is not positive.
If $k_i > 0$, it is at most $k_i / (1 + k_i)$, which is less than the share $p_i$ of player $i$ by \eqref{eq:cycle:slopes}.
Since the shares sum to one, this is a contradiction.
\end{proof}

\subsection{Proof of Theorem~\ref{thm:lottery}}\label{app:thm:lottery:proof}

\begin{proof}
We prove the result for the impact function $f = f_\beta$ in \eqref{eq:saturating} for every $\beta \ge 0$.
The two impact functions in the theorem correspond to $\beta = 0$ and $\beta = 1$.
The inverse $g = f^{-1}$ has the derivative $g'(x) = (1 - x)^{-1 - \beta}$.

For small $\ell, \delta > 0$, we let
\[
    p_0 = \frac{1}{2 + \ell} , \qquad
    k = \lfloor m p_0 \rfloor , \qquad
    c_1 = c_2 = \frac{(\ell \delta)^{1 + \beta}}{4} , \qquad
    c_3 = \frac12 .
\]
Since $p_0$ is only slightly less than $1 / 2$, a small impact of player~3 suffices to bring the shares of the other two players below $p_0$ when their efforts agree.
We first choose a speed $d_0 \in (0, 1)$ for which there will be an attracting periodic orbit, then $\delta$, then $\ell$, and finally a sufficiently large $m$.
After that, only the speed $d$ of player~3 varies.

We first show that the equilibrium is locally exponentially stable and that it suffices to study the plane on which players~1 and~2 have the same effort.
We then prove part~(ii), and after that parts~(i) and~(iii).

\paragraph{The best responses.}
Let $b(s)$ be the optimal impact of player~1 or player~2 when the total impact of the other players is $s$, and let $b_3(s)$ be the corresponding function for player~3.
We have
\[
    V_{m,k}'(p) = \Pr[\operatorname{Binomial}(m - 1, p) < k] ,
\]
since winning one more draw increases the number of prizes that a player uses by one if she wins fewer than $k$ of the other draws, and by zero otherwise.
Since $1 \le k < m$, this derivative strictly decreases from one at $p = 0$ to zero at $p = 1$.
If $0 < s < 2$, the marginal benefit of effort at zero effort is $1 / s$, which exceeds the marginal cost of every player.
Hence player $i$'s optimal impact $b_i$ is positive, and it is the unique solution in $(0, 1)$ of
\begin{equation}\label{eq:lottery:response}
    V_{m,k}'\left(\frac{b_i}{s + b_i}\right) \frac{s}{(s + b_i)^2} = \frac{c_i}{(1 - b_i)^{1 + \beta}} .
\end{equation}
The left side is strictly decreasing in $b_i$ and the right side is strictly increasing, so the best responses are analytic by the implicit function theorem.

As in \cref{app:thm:contest:proof}, every trajectory is bounded, every profile in its limit set has at least two positive efforts, and the equilibrium is unique.
Since all best responses are positive for $0 < s < 2$, the equilibrium is in the interior.
The same holds for the limit set.
Indeed, if some effort were zero at a point of a complete trajectory in the limit set, it would have a positive derivative there and would be negative before.

\paragraph{Reduction to a plane.}
We show that the efforts of players~1 and~2 approach each other exponentially.
Since their costs are low, their impacts can be very close to one.
To compare their efforts even in this region, let $w(x) = -\log(1 - x)$ and $W(s) = w(b(s))$.
We claim that $W'(s) \ge -1 / 2$.
Suppose that $b'(s) < 0$.
Then the share $b(s) / (s + b(s))$ is decreasing in $s$, so the marginal value at this share is increasing.
Taking logarithms in \eqref{eq:lottery:response} and differentiating, we obtain
\[
    \frac{-b'(s)}{1 - b(s)}
    \le \frac{1 - b(s) / s}{2 (1 - b(s)) + (1 + \beta) (s + b(s))} \le \frac12 .
\]
The first inequality implies that $s > b(s)$, so the denominator is at least $2 - b(s) + s > 2$, which gives the second inequality.
Since $W'(s) = b'(s) / (1 - b(s))$, this proves the claim.

Let $w_i = w(x_i)$.
For $i = 1, 2$, the dynamics of the efforts give
\[
    \dot w_i = J_\beta(W(s_i) - w_i) , \qquad
    J_0(z) = z , \qquad J_\beta(z) = \frac{e^{\beta z} - 1}{\beta} \quad (\beta > 0) .
\]
This follows from $y_i = J_\beta(w_i)$, $J_\beta'(w) = e^{\beta w}$, and the identity $J_\beta(W) - J_\beta(w) = e^{\beta w} J_\beta(W - w)$.
If $w_1 > w_2$, then $s_2 - s_1 = x_1 - x_2 \le w_1 - w_2$.
Hence by the claim, the argument of $J_\beta$ is smaller for player~1 than for player~2 by at least $(w_1 - w_2) / 2$.
Since the derivative of $J_\beta$ is bounded below by a positive constant on bounded intervals, $|w_1 - w_2|$ decreases exponentially.
Thus the limit set lies on the plane $y_1 = y_2$, which is invariant.

\paragraph{Local stability.}
On this plane, let $x = x_1 = x_2$ and $z = x_3$.
At the equilibrium, let $u = b'(x + z)$ and $v = b_3'(2 x)$.
Both are at least $-1 / 2$ by \cref{app:thm:contest:proof}.
We also have $s b_i'(s) < b_i(s)$ for every player, since otherwise the optimal share would not be decreasing in $s$, and then the left side of \eqref{eq:lottery:response} would decrease and the right side would increase.
Hence $u < x / (x + z)$ and $v < z / (2 x)$.
In the coordinates $(y_1, y_3)$ of the plane, the linearization has the trace $u - 1 - d < 0$ and the determinant $d [1 - u (1 + 2 v)]$, which is positive by these bounds.
The third eigenvalue, for the direction $(1, -1, 0)$, is $-1 - u \le -1 / 2$.
This proves that the equilibrium is locally exponentially stable for every $d > 0$.

It follows that every trajectory converges to the equilibrium if there is no periodic orbit on the plane.
Indeed, consider a trajectory through a point of the limit set.
It stays in the limit set, which is a compact subset of the plane that contains only positive efforts.
If the limit set does not contain the equilibrium, there is a periodic orbit in it by the Poincar\'e--Bendixson theorem.
If it does, the original trajectory converges, since the equilibrium is locally attracting.

\paragraph{The dynamics if the first two impacts are close to one.}
To construct a periodic orbit, we first replace $V_{m,k}$ by $V_\infty(p) = \min\{p, p_0\}$.
For a given $\ell$, we have
\[
    \sup_{0 \le p \le 1} |V_{m,k}(p) - V_\infty(p)| \le \frac{1}{2 \sqrt m} + \frac1m ,
\]
where the two terms bound the standard deviation of $N / m$ in \eqref{eq:capped} and the effect of rounding $m p_0$ down.
For $V_\infty$, the optimal efforts are also unique, since a player's utility is strictly concave until her share reaches $p_0$ and decreasing after that.
Hence as $m$ tends to infinity, the optimal efforts for $V_{m,k}$ converge to those for $V_\infty$, uniformly for $s$ in compact intervals of positive numbers.

We study the region where the first two impacts are $1 - O(\ell)$ and the third one is $O(\ell)$.
We use the coordinates
\[
    R = \frac{1 - x}{\ell} , \qquad
    Z = \frac z\ell , \qquad
    U = H(R) = \ell^\beta [y_1 - g(1 - \ell)] , \qquad
    H(R) =
    \begin{cases}
        -\log R & \text{if } \beta = 0 , \\
        (R^{-\beta} - 1) / \beta & \text{if } \beta > 0 .
    \end{cases}
\]
Thus $U$ is an affine function of the effort of player~1.

For $V_\infty$, the optimal impact of player~1 against $s = x + z = 1 + \ell (Z - R)$ is the smaller one of two numbers.
The first is $s / (1 + \ell)$, which gives her the share $p_0$.
The second is her optimal impact $b$ for the linear value function $V(p) = p$, which solves
\[
    1 - b = \ell \delta \left[\frac{(b + s)^2}{4 s}\right]^{1 / (1 + \beta)} .
\]
Hence as $\ell$ tends to zero, the optimal value of $R$ tends to $\max\{R + 1 - Z, \delta\}$.
For player~3, the total impact of the other players is $s = 2 - 2 \ell R$, and for small $\ell$ her optimal share is less than $p_0$.
For the linear value function, her optimal impact solves $s / (s + b)^2 = (1 - b)^{-1 - \beta} / 2$, which has the solution zero at $s = 2$, and the derivative of the solution there is $-1 / [2 (2 + \beta)]$.
Hence her optimal impact is $\ell (\kappa R + o(1))$ with
\[
    \kappa = \frac{1}{2 + \beta} ,
\]
and since $g'(0) = 1$, we get $\dot Z = d [\kappa R - Z + o(1)]$.

Let $Y = Z - 1$.
By these expansions, for given $d, \delta > 0$, the vector fields for $V_\infty$ in the coordinates $(U, Y)$ converge as $\ell$ tends to zero, uniformly on compact sets with $R > 0$ and $Y \ge -1$.
The limiting dynamics are
\begin{equation}\label{eq:lottery:limit}
    \dot U = H(\max\{R - Y, \delta\}) - U , \qquad
    \dot Y = -d (1 + Y - \kappa R) , \qquad
    R = H^{-1}(U) .
\end{equation}

\paragraph{The periodic orbit for an intermediate speed.}
We show that if $d = d_0$ is sufficiently small and $\delta$ is sufficiently small given $d_0$, then under \eqref{eq:lottery:limit}, every trajectory that starts on the segment
\begin{equation}\label{eq:lottery:segment}
    R = 1 , \qquad -1 \le Y \le -\frac{19}{20} , \qquad \dot R > 0
\end{equation}
returns to the interior of this segment.
A return consists of two parts.
In the first part, players~1 and~2 reduce their impacts, player~3 raises hers, and then players~1 and~2 begin to raise their impacts again.
At the end of this part, the impact of player~3 is higher than $\ell$, i.e., $Y$ is positive.
In the second part, the impacts of players~1 and~2 are so close to one that player~3 has time to reduce her effort almost to zero.

We begin with the first part.
Let $\delta < 1 / 8$.
Since $H'(R) = -R^{-1 - \beta}$, \eqref{eq:lottery:limit} gives
\begin{equation}\label{eq:lottery:integral}
    \dot R = \int_R^{\max\{R - Y, \delta\}} \left(\frac Rr\right)^{1 + \beta} \dd r .
\end{equation}
Let $\xi = \sqrt{d \kappa} \, R$ and $\tau = \sqrt{d \kappa} \, t$, and use primes for derivatives with respect to $\tau$.
Then
\[
    \xi' = \dot R , \qquad
    Y' = \xi - \sqrt{\frac d\kappa} \, (1 + Y) .
\]
As $d$ tends to zero, these equations converge to $\xi' = -Y$ and $Y' = \xi$, uniformly on compact sets with $\xi > 0$.
The solution of the limiting system that starts at $(\xi, Y) = (0, -A)$ is $(A \sin \tau, -A \cos \tau)$.
Hence we expect $\xi$ to become small again when $Y$ is close to $A$.

To make this precise, let $19 / 20 \le A \le 1$, and start at $R = 1$ and $Y = -A$.
All estimates below are uniform in $A$.
Since $\dot Y = d \kappa R > 0$ at $Y = -1$, we have $Y > -1$ at all positive times.
The convergence to the limiting system holds only if $\xi$ is bounded away from zero, so we consider the beginning and the end separately.
Let $\eta > 0$ be small.
\begin{itemize}
    \item As long as $R \ge 1$ and $-1 \le Y \le -1 / 2$, the integral in \eqref{eq:lottery:integral} is at least $2^{-2 - \beta}$. Hence $\xi$ reaches $\eta$ after the rescaled time $O(\eta)$, and until then $Y$ changes only by $O(\eta^2 + \eta \sqrt d)$.
    \item Until $\xi$ falls to $\eta$ again, the trajectory is close to one of the limiting system if $d$ is small. Thus at this time, $Y$ is close to $A$, up to an error that tends to zero with $\eta$ and $d$.
    \item From then on, as long as $R \ge 1 / 4$ and $Y \ge 1 / 2$, \eqref{eq:lottery:integral} gives $\dot R \le -\min\{Y, R - \delta\} \le -1 / 8$. Hence $R$ reaches $1 / 4$ after the rescaled time $O(\eta)$, and $Y$ again changes only slightly.
\end{itemize}
If we choose $\eta$ small and then $d$ small, we therefore have $3 / 4 < Y < 5 / 4$ when $R$ reaches $1 / 4$.

We now turn to the second part.
If $d$ is small, then $Y > 1 / 2$ and $R \le 1 / 4$ for the next unit of time.
Hence $\dot U = H(\delta) - U$, and at the end of this unit of time, $U$ is at least $(1 - e^{-1}) H(\delta)$, which tends to infinity as $\delta$ tends to zero.
Fix $0 < \lambda < 1 / 100$.
Then $R < \lambda$ at this time if $\delta$ is small.
As long as $R \le 1$, we have $\dot U \ge H(2) - U$ since $Y \ge -1$.
Hence the time until $R$ returns to $\lambda$ tends to infinity as $\delta$ tends to zero.
It is finite, since otherwise $Y$ would eventually stay below $-9 / 10$, and then $\dot U \le H(9 / 10) - U$ with $H(9 / 10) < H(\lambda)$.
During this long time $R \le \lambda$, so by the second equation of \eqref{eq:lottery:limit}, when $R$ returns to $\lambda$ we have
\[
    -1 < Y \le -1 + \kappa \lambda + o(1)
\]
as $\delta$ tends to zero, for a given $d$.
Finally, while $\lambda \le R \le 1$ and $Y \le -19 / 20$, $\dot R$ is bounded below by a positive constant that depends only on $\lambda$ and $\beta$.
Thus the time until $R$ returns to one is bounded, and in this time $Y$ changes by $O(d)$.
We choose $d_0$ so small that this change is small, too, and then $\delta$ sufficiently small.
Then the trajectory returns to the interior of the segment~\eqref{eq:lottery:segment}.

For these parameters, the trajectories between the start and the return stay in a compact set with $R > 0$, and they cross the line $R = 1$ with nonzero velocity.
The limiting vector field is locally Lipschitz.
Hence for sufficiently small $\ell$ and then sufficiently large $m$, the trajectories of the contest that start on the segment also return to its interior.
This includes the starting point with $Y = -1$, i.e., the case in which player~3 initially exerts no effort.

For a finite $m$, the vector field on the plane is analytic near these trajectories, and at zero effort of player~3 it has an analytic extension.
Hence the return map on the segment is analytic, and it is strictly increasing since trajectories in the plane do not cross and all of them pass through the segment in the same direction.
Its difference from the identity is positive at the left endpoint and negative at the right one, and its zeros are isolated.
Thus at some zero it changes from positive to negative.
Since the return map is increasing, this fixed point attracts nearby points on both sides, so we obtain a periodic orbit that is attracting within the plane.

It remains to show that this orbit also attracts nearby trajectories that start off the plane.
We define the segment and its return map for these trajectories in the same way, using the average of the first two efforts, and we add the coordinate $w_1 - w_2$.
Near the fixed point, the time between two returns is bounded away from zero, so $|w_1 - w_2|$ decreases by a constant factor from one return to the next.
On a small closed interval around the fixed point, the return map of the plane moves both endpoints inward and has no other fixed point.
By continuity, the product of this interval with a sufficiently small interval around zero for the coordinate $w_1 - w_2$ is mapped into itself.
For a trajectory that starts in this set, the values of $Y$ at successive returns follow the increasing return map of the plane up to errors that tend to zero.
Hence their smallest and largest limit points are both fixed points, so they converge to the fixed point.
Since we can choose these sets arbitrarily small, the periodic orbit is attracting in all three coordinates.

\paragraph{Part~(i): bounds on a periodic orbit.}
We now show that for $d \ge 1$, there is no periodic orbit on the plane if $\delta$ and $\ell$ are sufficiently small and $m$ is sufficiently large.
Since the construction above works for the same $d_0$ and all sufficiently small $\delta$, then all sufficiently small $\ell$, and then all sufficiently large $m$, both parts then hold for the same contest.
We bound the region in which a periodic orbit could lie and show that the divergence is negative there.
All estimates are uniform in $d \ge 1$.

Let $h = 1 + \ell + \ell^2$.
We claim that for $0 < s < 2$ and some constant $\theta > 0$,
\begin{equation}\label{eq:lottery:bounds}
    \min\left\{\frac sh, 1 - 4 \ell \delta\right\} \le b(s) \le 1 - \frac{\ell \delta}{2} , \qquad
    b_3(s) \ge \theta \min\{s, 2 - s\} .
\end{equation}
To prove the first inequality, consider the impact $\min\{s / h, 1 - 4 \ell \delta\}$ of player~1.
Her share is then at most $1 / (1 + h) < p_0$, so $V_{m,k}' > 3 / 4$ at this share if $m$ is sufficiently large, by concentration of the binomial distribution.
Moreover, the derivative of her share with respect to her impact is at least $1 / (4 s) \ge 1 / 8$.
Hence her marginal benefit is at least $3 / 32$, whereas her marginal cost is at most $1 / (4 \cdot 4^{1 + \beta}) \le 1 / 16$.
For the second inequality, note that at an impact $b \ge 1 / 2$, her marginal benefit is at most $1 / (4 b) \le 1 / 2$, whereas her marginal cost at $1 - \ell \delta / 2$ is $2^{1 + \beta} / 4 \ge 1 / 2$.
For player~3, Markov's inequality gives $V_{m,k}'(p) \ge 1 - (m - 1) p / k \ge 1 - 3 p$.
If $s \le 1$ and her impact is $\theta s$, her marginal benefit is at least $(1 - 3 \theta) / (1 + \theta)^2$, and her marginal cost is at most $(1 - \theta)^{-1 - \beta} / 2$.
If $s \ge 1$, then at zero effort her marginal benefit exceeds her marginal cost by $(2 - s) / (2 s) \ge (2 - s) / 4$, and at the impact $\theta (2 - s)$ this difference is smaller by at most $O(\theta) (2 - s)$.
This proves the last inequality for a small constant $\theta$.

Suppose that there is a periodic orbit on the plane.
At the point where $x$ is largest, $x = b(x + z)$, so $R \ge \delta / 2$ on the whole orbit by \eqref{eq:lottery:bounds}.
Since $f$ is concave, $\dot x \ge b(x + z) - x$, and hence
\begin{equation}\label{eq:lottery:increase}
    \dot R \le \max\left\{\frac{R + 1 + \ell - Z}{h}, 4 \delta\right\} - R \le 1 + \ell .
\end{equation}
Let $R_*$ be the largest value of $R$ on the orbit, and let $L = 1 - \ell R_*$ be the smallest value of $x$.
If $R_* > 4 \delta$, then at the corresponding point $L = b(L + z)$ and hence $z \le (h - 1) L$ by \eqref{eq:lottery:bounds}.

We first show that $R_* = O(1)$.
Suppose that $R_* \ge 4$.
By \eqref{eq:lottery:increase}, during the unit of time before $R$ reaches $R_*$, the total impact $2 x$ of player~3's opponents is between $2 L$ and $2 L + 2 \ell (1 + \ell) \le 1 + L$.
Averaging her optimal effort over this unit of time and using the concavity of $f$, we obtain from \eqref{eq:lottery:bounds} that
\[
    (h - 1) L \ge z \ge (1 - e^{-1}) \, \theta \min\{2 L, 1 - L\} .
\]
For small $\ell$, the minimum has to be $1 - L$, so $\ell R_* = 1 - L = O(\ell)$.
Thus $R_* = O(1)$ in all cases.
At the point where $z$ is largest, $z$ is at most the optimal impact of player~3 for the linear value function when the impacts of the other two players sum to $2 - O(\ell)$.
Hence $Z = O(1)$ as well.

We can therefore use the expansions above uniformly on the orbit.
In the rest of this part, $o(1)$ denotes an error that is arbitrarily small if we choose $\ell$ sufficiently small and then $m$ sufficiently large, for the given $\delta$.
Since $\dot Z = d [\kappa R - Z + o(1)]$ and $R$ increases at most at the rate $1 + \ell$, integrating over the past gives
\[
    Z \ge \kappa \left[R - \frac{1 + \ell}{d}\right] - o(1) .
\]
At the point with $R = R_* > 4 \delta$, we also have $Z \le 1 + \ell$.
It follows in all cases that on the whole orbit
\begin{equation}\label{eq:lottery:region}
    R \le R_* \le \frac1\kappa + 1 + o(1) , \qquad
    Z \le \kappa R_* + o(1) \le 1 + \kappa + o(1) .
\end{equation}

\paragraph{Part~(i): the divergence.}
Let $R_b = (1 - b(x + z)) / \ell$ be the optimal value of $R$.
In effort coordinates, the divergence of the vector field on the plane is
\[
    b'(x + z) \frac{g'(b(x + z))}{g'(x)} - 1 - d
    = b'(x + z) \left(\frac{R}{R_b}\right)^{1 + \beta} - 1 - d .
\]
Since $b'(s) < b(s) / s \le 1 + o(1)$ in the region above and $d \ge 1$, it suffices to show that $(R / R_b)^{1 + \beta}$ is at most a constant less than two.
By \eqref{eq:lottery:region} and since the share for $V_\infty$ is at most $p_0$,
\begin{equation}\label{eq:lottery:target}
    R_b \ge R + 1 - Z - o(1) \ge R - \kappa - o(1) .
\end{equation}
Hence we need a lower bound on $R$.
We claim that $R \ge 1 / \kappa - 1 + \zeta$ on the orbit for some constant $\zeta > 0$, where $1 / \kappa - 1 = \beta + 1$.

As in \eqref{eq:lottery:integral}, $\dot R$ is the integral of $(R / r)^{1 + \beta}$ over $r$ from $R$ to $R_b$.
Suppose that $R \ge \beta + 1$ and $R_b < R$.
Then $R - R_b \le \kappa + o(1)$ by \eqref{eq:lottery:target}, and $\kappa / (\beta + 1) = 1 / [(\beta + 1) (\beta + 2)]$, so the average of $(R / r)^{1 + \beta}$ over $[R_b, R]$ is at most
\[
    \int_0^1 \left(1 - \frac{u}{(\beta + 1) (\beta + 2)}\right)^{-1 - \beta} \dd u + o(1) .
\]
By Bernoulli's inequality, the integrand is at most $1 / (1 - u / (\beta + 2))$, which is less than two for $u < 1$.
Hence there is a constant $K < 2$ such that for every $\epsilon > 0$, if $\ell$ is sufficiently small and $m$ is sufficiently large,
\begin{equation}\label{eq:lottery:drop}
    \dot R \ge -K \max\{Z - 1 + \epsilon, 0\} \qquad \text{if } R \ge \frac1\kappa - 1 .
\end{equation}

Since $\kappa \le 1 / 2$, we can choose $0 < \eta < 1 - K \kappa$ and $\epsilon > 0$ with $\epsilon < \kappa \eta / 2$ and $K (\kappa + \epsilon) < 1 - \eta$.
As long as $R \le 1 / \kappa - \eta$, we have $\dot Z \le d (1 - \kappa \eta / 2 - Z)$.
This cannot be true on the entire orbit, since then $Z \le 1 - \kappa \eta / 2$, and hence $R_b > R$ and $\dot R > 0$ everywhere.
Consider a time at which $R$ falls below $1 / \kappa - \eta$.
By \eqref{eq:lottery:region} and the bound on $\dot Z$, the integral of $\max\{Z - 1 + \epsilon, 0\}$ from this time until $R$ next exceeds $1 / \kappa - \eta$ is at most $(\kappa + \epsilon + o(1)) / d$.
Hence by \eqref{eq:lottery:drop}, $R$ falls in the meantime by at most $K (\kappa + \epsilon + o(1)) / d$, which is less than $1 - \eta$ by a constant.
In particular, $R$ does not reach $1 / \kappa - 1$, so the assumption in \eqref{eq:lottery:drop} remains true.
This proves the claim.

By this claim, \eqref{eq:lottery:region}, and the positive minimum of $Z$ on the orbit, the orbit lies in a rectangle in the coordinates $(R, Z)$, which is also a rectangle in the effort coordinates.
In this rectangle, \eqref{eq:lottery:target} and Bernoulli's inequality give
\[
    \left(\frac{R}{R_b}\right)^{1 + \beta}
    \le \left(1 - \frac{\kappa}{\beta + 1 + \zeta}\right)^{-1 - \beta} + o(1) ,
\]
which is at most a constant less than two.
Hence the divergence is negative in the whole rectangle, which contradicts Bendixson's criterion.
This proves part~(i).

\paragraph{Part~(iii).}
Now $\delta$, $\ell$, and $m$ are fixed, and $d$ tends to zero.
Every periodic orbit on the plane lies in a compact set of profiles with positive efforts that does not depend on $d$.
Indeed, $x$ and $z$ are bounded away from one, since the optimal efforts are bounded.
At a point where $x$ is smallest, $x = b(x + z)$.
As $s$ tends to zero, $b(s) > 2 s$ eventually, since the marginal benefit in \eqref{eq:lottery:response} at the impact $2 s$ is $V_{m,k}'(2 / 3) / (9 s)$, which tends to infinity.
Hence $x = b(x + z)$ is impossible if $x + z$ is small, so $x$ is at least the minimum of $b$ on a compact interval of positive numbers.
At a point where $z$ is smallest, $z = b_3(2 x)$, so $z$ is also bounded away from zero.

For each $z$ in this compact range, the equation $b(x + z) = x$ has exactly one solution $x \in (0, 1)$, since $b(s) / s$ is strictly decreasing and $x / (x + z)$ is strictly increasing in $x$.
Let $y$ be the common effort of players~1 and~2, and write the dynamics on the plane as
\[
    \begin{aligned}
        \dot y & = F(y, y_3) = g\big(b(f(y) + f(y_3))\big) - y , \\
        \dot y_3 & = d \, G(y, y_3) = d \, \big[g\big(b_3(2 f(y))\big) - y_3\big] .
    \end{aligned}
\]
On the curve $F = 0$, we have $\partial F / \partial y = b'(x + z) - 1 < 0$, since $b'(x + z) < x / (x + z)$ there.
Hence this curve is the graph of a smooth function $y = q(y_3)$.
At the points of a periodic orbit at which $y - q(y_3)$ is largest or smallest,
\[
    F(y, y_3) = d \, q'(y_3) \, G(y, y_3) = O(d) .
\]
By compactness and since $F$ has only one zero for each $y_3$, the largest and the smallest value of $y - q(y_3)$ on a periodic orbit tend to zero with $d$, uniformly over all periodic orbits.
Thus for small $d$, every periodic orbit lies in a thin strip around the graph in which $\partial F / \partial y < 0$.
The divergence $\partial F / \partial y + d \, \partial G / \partial y_3 = \partial F / \partial y - d$ is negative in this strip, and the strip is simply connected.
Hence by Bendixson's criterion, there is no periodic orbit, which proves part~(iii).
\end{proof}

\subsection{Proof of Theorem~\ref{thm:cycle:gifts}}\label{app:cycle:gifts}

\begin{proof}
We construct the game that we described in \cref{sec:failure:gifts}.
It depends on a large parameter $K$, which scales the budgets.
We first define the preferences of the five donors.
We then study six long intervals of time, during each of which the same budget constraints bind, and the short transitions between them.
Finally, we show that the return map is a contraction for large $K$, and we allow all donors to give to all projects.

\paragraph{The donors.}
The projects are $A$, $B$, $C$, and $D$.
We number the three donors with the smaller budgets by $0$, $1$, and $2$, and we compute with these numbers modulo three.
Donor $i$ has the budget $K_i = k_i K$ for a constant $k_i$ that we choose below, and she can give to two projects.
These are $(C, D)$ for donor~$0$, $(A, B)$ for donor~$1$, and $(A, C)$ for donor~$2$.
Let $X_i$ be her gift to the second project of this pair, so she gives $K_i - X_i$ to the first one.
The other two donors, whom we call the large donors, have the budget $K^2$ each.
One of them can give to $A$, $B$, and $D$, and the other one to $C$ and $D$.
We choose the unit of time such that the large donors have the speeds $1$ and $\gamma$, and we denote the speeds of the other donors by $a_0$, $a_1$, and $a_2$.

Let $z_j$ be the difference between the total funding of project $j$ and the funding that it would have if every donor divided her budget equally among her projects.
In particular, $\sum_j z_j = 0$.
Each donor's marginal benefit from a project $j$ will be an affine function of $z_j$ with a negative slope.
Adding a constant to all marginal benefits of a donor does not change her best responses, so we can make them positive for all possible totals.

The marginal benefit of a large donor from project $j$ is $-z_j / \pi_j$ plus a constant, where the weights $\pi_j > 0$ of her projects sum to one.
If her best response is in the interior, it equalizes these marginal benefits, and hence it changes her gift to project $j$ by
\begin{equation}\label{eq:gifts:large}
    \pi_j \sum_l z_l - z_j ,
\end{equation}
where the sum is over her projects.
The weights are close to
\[
    (\pi_A, \pi_B, \pi_D) = (0, 1, 0) \qquad \text{and} \qquad
    (\pi_C, \pi_D) = \left(1 - \frac\eta\gamma, \frac\eta\gamma\right)
\]
for a small constant $\eta \in (0, \gamma)$.
More precisely, for a much smaller constant $\delta > 0$, we use the convex combination of these weights and equal weights in which the equal weights have the coefficient $\delta$.

For donors $0$, $1$, and $2$, only the difference between their two marginal benefits matters.
We choose the slopes of the marginal benefits such that this difference, the second project minus the first one, is
\[
    \begin{aligned}
        \phi_0(z) & = 1 + \delta z_C - (1 - \delta) z_D , \\
        \phi_1(z) & = d_1 + \delta z_A - (1 - \delta) z_B , \\
        \phi_2(z) & = d_2 + (1 - \delta) z_A - \delta z_C
    \end{aligned}
\]
with constants $d_1, d_2 > 0$ that we choose below.
Thus if donor $i$ moves the amount $\phi_i(z)$ from the first to the second project, her marginal benefits become equal.
Her best response makes this change as far as her budget allows it.

\paragraph{The dynamics.}
Let $v_i = \dot X_i$, let $E$ be the matrix with the columns $e_D - e_C$, $e_B - e_A$, and $e_C - e_A$, and let $L_\delta z$ be the contribution of the large donors to $\dot z$, which is given by \eqref{eq:gifts:large}.
Then
\begin{equation}\label{eq:gifts:cycle}
    v_i = a_i [\phi_i(z)]_{[-X_i, K_i - X_i]} , \qquad
    \dot z = L_\delta z + E v ,
\end{equation}
where $[\cdot]_{[-X_i, K_i - X_i]}$ denotes the projection onto this interval.
Here we assumed that the best responses of the large donors are in the interior.
This is true if $K$ is large and $z$ is bounded independently of $K$, which we will verify for the trajectories below.
Indeed, as explained in \cref{sec:failure:gifts}, the vectors $z$ and $X$ determine all gifts.
Hence the gifts of the large donors differ from an equal division, in which all of them are of order $K^2$, only by $O(K)$, and their best responses change them only by $O(1)$.

We do most of the analysis for $\delta = 0$ and extend it to small $\delta > 0$ at the end.
Let
\[
    u = -z_A , \qquad w = z_A + z_B , \qquad c = z_D , \qquad \Gamma = 1 + \gamma .
\]
For $\delta = 0$, the equations \eqref{eq:gifts:cycle} become
\begin{equation}\label{eq:gifts:three}
    \begin{aligned}
        \dot u & = -u + v_1 + v_2 , \qquad \dot w = c - v_2 , \qquad \dot c = -\Gamma c - \eta w + v_0 , \\
        \phi_0 & = 1 - c , \qquad \phi_1 = d_1 - u - w , \qquad \phi_2 = d_2 - u .
    \end{aligned}
\end{equation}
We use the constants
\[
    h_i = \frac{a_i}{1 + a_i} , \qquad \theta = \frac{a_0}{2} , \qquad
    d_1 = \frac\theta\eta , \qquad d_2 = \frac{2}{h_2} .
\]
Thus $d_1$ is large if $\eta$ is small.

\paragraph{Six long intervals.}
We say that donor $i$ is free if her budget constraint does not bind, i.e., if $v_i = a_i \phi_i(z)$.
The periodic orbit passes through six long intervals in the order $P_0, S_0, P_1, S_1, P_2, S_2$.
\begin{itemize}
    \item In $P_i$, the donors $i$ and $i + 1$ are free, and donor $i + 2$ gives almost her whole budget to her second project. In this interval, $X_i$ increases and $X_{i + 1}$ decreases until it is almost zero.
    \item In $S_i$, only donor $i$ is free. Donor $i + 1$ gives almost everything to her first project and donor $i + 2$ to her second one. In this interval, $X_i$ increases until it is almost $K_i$. Then the donors $i + 1$ and $i + 2$ become free, which leads to $P_{i + 1}$.
\end{itemize}

In each interval, $z$ approaches a stationary value at which the free donors still shift their gifts at constant rates.
To compute it for $\delta = 0$, we let $v_m = a_m \phi_m$ for the free donors and $v_m = 0$ for the others and solve $u = v_1 + v_2$, $c = v_2$, and $\eta w = v_0 - \Gamma v_2$.
This gives
\begin{equation}\label{eq:gifts:patterns}
    \begin{array}{c|c|c}
        & (u, \eta w, c) & (v_0, v_1, v_2) \\ \hline
        P_0 & (-Q, a_0, 0) & (a_0, -Q, 0) \\
        S_0 & (0, a_0, 0) & (a_0, 0, 0) \\
        P_1 & (d_2 + q / a_2, \Gamma q, -q) & (0, d_2 + q / h_2, -q) \\
        S_1 & (h_1 d_1, 0, 0) & (0, h_1 d_1, 0) \\
        P_2 & (2, -2 \Gamma - a_0, 2) & (-a_0, 0, 2) \\
        S_2 & (2, -2 \Gamma, 2) & (0, 0, 2)
    \end{array}
\end{equation}
with
\[
    Q = \frac{h_1 (a_0 - \theta)}{\eta} , \qquad
    q = \frac{\theta - \eta d_2 / h_1}{\Gamma + \eta (1 / (a_2 h_1) + 1 / a_1)} .
\]
If $\eta$ is small, then $Q$ and $q$ are positive.
Moreover, $\phi_{i + 2}$ is positive in $P_i$ and $S_i$, and $\phi_{i + 1}$ is negative in $S_i$, so the constraints of the donors who are not free indeed bind.

Let $p_i$ and $-q_i$ be the rates in the table at which $X_i$ and $X_{i + 1}$ change in $P_i$, and let $r_i$ be the rate for $X_i$ in $S_i$.
We choose $k_2 = 1$, $k_0 = a_0 / 4$, and a constant $k_1 > \Gamma d_2 / \theta + 1 / h_2$.
Then for small $\eta$ and all $i$,
\begin{equation}\label{eq:gifts:times}
    \frac{q_i}{p_i} > \frac{k_{i + 1}}{k_i} ,
\end{equation}
since as $\eta$ tends to zero, $q_0 / p_0 = Q / a_0$ tends to infinity and $q_1 / p_1$ tends to $1 / (\Gamma d_2 / \theta + 1 / h_2)$, and since $q_2 / p_2 = a_0 / 2$.
Hence during $P_i$, the gift $X_{i + 1}$ falls from about $K_{i + 1}$ to zero before $X_i$ rises from about zero to $K_i$.

\paragraph{Convergence during the long intervals.}
We first show that the stationary values are stable.
Consider one of the six intervals, and suppose that the donors who are not free do not change their gifts.
Then $\dot z$ is an affine function of $z$.
Its matrix has nonnegative off-diagonal entries, and each of its columns sums to zero, since the donors only move money between projects.
Moreover, the large donors move part of any additional funding of $A$ to $B$, of $C$ to $D$, and of $D$ to $B$, even if $\delta = 0$.
Hence the exponential of this matrix is a nonnegative matrix whose columns sum to one, and all entries in its row for project $B$ are positive.
On vectors whose entries sum to zero, we can subtract the smallest entry of this row from all its entries without changing the product.
Thus on these vectors, the exponential is a strict contraction in the $\ell_1$ norm.
This holds uniformly for all small $\delta \ge 0$.
It follows that for small $\delta > 0$, there are also unique stationary values, which are close to the ones in \eqref{eq:gifts:patterns}, and that all signs above and \eqref{eq:gifts:times} remain true.
We use the same symbols for these values and rates.

Now suppose that the donors who are not free are only close to the endpoints at which their constraints bind.
Let $D_* > 1$ be larger than $2 |\phi_m|$ for every free donor $m$ in every row of \eqref{eq:gifts:patterns}, and let $\xi > 0$ be less than one tenth of $|\phi_m|$ for every donor $m$ in every row.
Suppose that at the beginning of an interval, $z$ has at most the distance $\xi$ from its stationary value in the $\ell_1$ norm, and that the distances of the constrained gifts from their endpoints sum to at most $\xi$.
As long as the constraints of the free donors do not bind, these distances decay exponentially, and in total they change $z$ by at most $2 \xi$.
Hence $z$ stays within $3 \xi$ of its stationary value.
In particular, the constraints of the other donors continue to bind, and $|\phi_m| < D_*$ for the free donors.
Moreover, $z$ converges to its stationary value exponentially, so the gift $X_m$ of a free donor changes at its stationary rate up to a total error of $O(1)$.

Consider an interval $P_i$ that starts with values of $X_i$ and $K_{i + 1} - X_{i + 1}$ between $2 D_*$ and a bound that does not depend on $K$.
If $K$ is large, $X_{i + 1}$ falls to $D_*$ after a time $K_{i + 1} / q_i + O(1)$, and then $X_i = (p_i / q_i) K_{i + 1} + O(1)$.
By \eqref{eq:gifts:times}, this is less than $K_i$ by an amount of order $K$.
We let the interval $P_i$ end at this time.
Similarly, if $S_i$ starts with such a value of $X_i$, then $K_i - X_i$ falls to $D_*$ after a time of order $K$, and we let $S_i$ end there.

\paragraph{The transitions between the intervals.}
We next follow the trajectories from the end of one long interval to the beginning of the next one.
We first let $\delta = 0$, and we assume that at the end of the long interval $z$ is exactly at its stationary value and the constrained gifts are exactly at their endpoints.
At the end of $P_i$, $X_{i + 1}$ continues to decrease at the rate $q_i$ until it is $q_i / a_{i + 1}$.
At this time, the constraint of donor $i + 1$ begins to bind, and we measure time from there.
As long as it continues to bind, $v_{i + 1} = -q_i e^{-a_{i + 1} t}$.
Similarly, after the end of $S_i$, we measure time from the moment at which $K_i - X_i$ has decreased to $r_i / a_i$.
As long as the constraint of donor $i$ continues to bind after that, $v_i = r_i e^{-a_i t}$.
In each case, we show that this constraint indeed continues to bind, that the right donors become or remain free, and that $z$ converges to the stationary value for the next interval.

We repeatedly use the equations for $w$ and $c$ in \eqref{eq:gifts:three}.
Let $(\beta, f) = (\Gamma, v_0)$ if donor~$0$ is not free, and $(\beta, f) = (\Gamma + a_0, a_0)$ if she is.
Then
\[
    \dot w = c - v_2 , \qquad \dot c = -\beta c - \eta w + f .
\]
For small $\eta$, let $\rho_1 > \rho_2 > 0$ be the numbers with $\rho_1 + \rho_2 = \beta$ and $\rho_1 \rho_2 = \eta$, and let
\[
    J(t) = \frac{\rho_1 e^{-\rho_2 t} - \rho_2 e^{-\rho_1 t}}{\rho_1 - \rho_2} , \qquad
    G(t) = \frac{e^{-\rho_2 t} - e^{-\rho_1 t}}{\rho_1 - \rho_2} .
\]
These functions are positive for $t > 0$, and $J(t) - \rho_1 G(t) = e^{-\rho_1 t} > 0$.
Differentiating the two equations and solving for $\dot w$, we obtain
\begin{equation}\label{eq:gifts:sign}
    \dot w(t) = J(t) \, \dot w(0) + G(t) \, \dot c(0) + \int_0^t \big[-J(t - s) \, \dot v_2(s) + G(t - s) \, \dot f(s)\big] \dd s .
\end{equation}
For example, if $\dot w$ and $\dot c$ are zero at the beginning, $f$ is constant, and $v_2$ increases, then $\dot w$ becomes negative.
We can also apply \eqref{eq:gifts:sign} from the time at which donor~$0$ becomes free, since $\dot w$ and $\dot c$ are continuous there.

\paragraph{From $P_i$ to $S_i$.}
Here we need to check that the constraint of donor $i + 1$ continues to bind, i.e., that $\phi_{i + 1} \le -X_{i + 1}$, and that $\phi_{i + 2}$ stays positive.
\begin{itemize}
    \item If $i = 0$, then $v_1 = -Q e^{-a_1 t}$ and $v_2 = 0$, so $\eta w = a_0$ and $c = 0$ do not change. Since $\dot u + u = v_1$, $u$ increases from $-Q$ to zero. Hence $\phi_1$ decreases from its initial value $-Q / a_1$, and $\phi_2 \ge d_2 > 0$.
    \item If $i = 1$, then $v_2 = -q e^{-a_2 t}$ and $v_0 = 0$. By \eqref{eq:gifts:sign}, $\dot w < 0$ and $w$ converges to zero, so $c = \dot w + v_2 < 0$ and $\phi_0 > 0$. In the equation $\dot u + (1 + a_1) u = a_1 (d_1 - w) + v_2$, the right side increases and $\dot u(0) = 0$, so $u$ increases. Hence $\phi_2$ decreases from its initial value $-q / a_2$. Moreover, $v_1 = \dot u + u - v_2 > 0$, so $X_1$ continues to increase.
    \item If $i = 2$, then $v_0 = -a_0 e^{-a_0 t}$ and $v_1 = 0$, so $u = v_2 = 2$ do not change. By \eqref{eq:gifts:sign}, $\dot w > 0$, and $\eta w$ converges to $-2 \Gamma$. Hence $c = \dot w + 2 \ge 2$, so $\phi_0 \le -1$, and $\phi_1 > 0$ since $w$ is negative.
\end{itemize}
Thus the constraints are those of $S_i$, and $z$ converges to the corresponding stationary value.

\paragraph{From $S_0$ to $P_1$.}
In this transition, $v_0 = a_0 e^{-a_0 t}$.
At first, $X_1 = 0$ and $X_2 = K_2$, so $v_1 = v_2 = 0$ and $u = 0$.
By \eqref{eq:gifts:sign}, $\dot w = c < 0$, and $w$ would decrease from $a_0 / \eta$ to zero if nothing else changed.
Moreover, $c \ge -a_0 / \Gamma$ since $\eta w \le a_0$.
When $w$ reaches $d_1 = \theta / \eta$, donor~$1$ becomes free.
This takes at least the time $\Gamma (a_0 - \theta) / (a_0 \eta)$, so from then on $v_0$ is arbitrarily small if $\eta$ is small.
After this time, $\dot u + (1 + a_1) u = a_1 (d_1 - w)$.
Differentiating this equation, we see that $0 < \dot u \le h_1 a_0 / \Gamma$, and hence $v_1 = \dot u + u > 0$.
If donor~$2$ never became free, $u$ would tend to $h_1 d_1 > d_2$.
Hence $u$ reaches $d_2$, and at this time donor~$2$ becomes free as well.

From then on, let $e = u - d_2$ and $g = d_1 - w - d_2 / h_1$.
By \eqref{eq:gifts:three},
\[
    \dot e = a_1 g - (1 + a_1 + a_2) e , \qquad
    \dot g = -c - a_2 e , \qquad
    \dot c = -\Gamma c - \theta + \eta \left(g + \frac{d_2}{h_1}\right) + v_0 ,
\]
and therefore
\begin{equation}\label{eq:gifts:second}
    \ddot e + (1 + a_1 + a_2) \dot e + a_1 a_2 e = -a_1 c .
\end{equation}
We claim that $-2 a_0 / \Gamma < c < 0$ from then on.
This is true at the beginning.
As long as it is true, \eqref{eq:gifts:second} shows that $e$, $\dot e$, and hence $g$ are bounded by constants that do not depend on $\eta$.
Thus if $\eta$ is small, $\dot c$ is close to $-\Gamma c - \theta$, so it is negative at $c = 0$ and positive at $c = -2 a_0 / \Gamma$.
This proves the claim.

Let $\mu_1 > \mu_2 > 0$ be the decay rates of \eqref{eq:gifts:second}, i.e., the zeros of $\mu^2 - (1 + a_1 + a_2) \mu + a_1 a_2$.
This polynomial is negative at $\mu = a_2$, so $\mu_2 < a_2$.
By \eqref{eq:gifts:second}, $\dot e + \mu_2 e$ has the derivative $-\mu_1 (\dot e + \mu_2 e) - a_1 c$.
It is positive at the beginning, and since $c < 0$, it stays positive.
It follows that $e > 0$, $v_2 = -a_2 e < 0$, and $v_1 = \dot e + d_2 + (1 + a_2) e > 0$, so donors~$1$ and~$2$ stay free.
Since $c < 0$, we have $\phi_0 > 1$, so the constraint of donor~$0$ continues to bind.
Hence $z$ converges to the stationary value for $P_1$.

\paragraph{From $S_1$ to $P_2$.}
In this transition, $v_1 = h_1 d_1 e^{-a_1 t}$.
At first, $X_2 = 0$ and $X_0 = K_0$, and $w = c = 0$.
Since $\dot u + u = v_1$, $u$ decreases from $h_1 d_1$, and when it reaches $d_2$, donor~$2$ becomes free.
From then on,
\[
    \dot u + (1 + a_2) u = a_2 d_2 + v_1 , \qquad v_2 = a_2 (d_2 - u) ,
\]
so $u$ continues to decrease to two, and $v_2$ increases from zero to two.
At the time at which donor~$2$ becomes free, $v_1 \le u = d_2$ since $\dot u \le 0$.
Hence the speed of this convergence does not depend on $\eta$.

As long as donor~$0$ is not free, \eqref{eq:gifts:sign} shows that $\dot w < 0$, and $\eta w$ would tend to $-2 \Gamma$ and $c$ to two if nothing else changed.
Moreover, $\ddot c + \Gamma \dot c = -\eta \dot w > 0$, so $c$ increases from zero.
When $c$ reaches one, donor~$0$ becomes free.
At this time, $\dot c \ge 0$, so $\eta w \le -\Gamma$.
Since $\dot w \ge -2$, this happens at least the time $\Gamma / (2 \eta)$ after donor~$2$ became free.
Thus if $\eta$ is small, then $v_2$ is close to two and $\dot w = 1 - v_2$ is close to $-1$, whereas $\dot c \le \Gamma$ since $\eta w \ge -2 \Gamma$.
From now on, $\beta = \Gamma + a_0$, so $\rho_1$ is close to $\Gamma + a_0$ and $\rho_1 \dot w + \dot c < 0$ at this time.
Since $J > \rho_1 G$, \eqref{eq:gifts:sign} shows that $\dot w$ stays negative.
Then $\ddot c + \beta \dot c = -\eta \dot w > 0$, so $c$ continues to increase, $\phi_0 = 1 - c$ stays negative, and donor~$0$ stays free.
In the whole transition, $w \le 0$ and $u \le h_1 d_1$, so $\phi_1 \ge d_1 - h_1 d_1 = h_1 d_1 / a_1$, and the constraint of donor~$1$ continues to bind.
Hence $z$ converges to the stationary value for $P_2$.

\paragraph{From $S_2$ to $P_0$.}
In this transition, $v_2 = 2 e^{-a_2 t}$.
At first, $X_0 = 0$ and $X_1 = K_1$.
Since $\dot u + u = v_2$, $u$ decreases from two toward zero.
By \eqref{eq:gifts:sign}, $w$ increases from $-2 \Gamma / \eta$ toward zero.
Moreover, $\ddot c + \Gamma \dot c = -\eta \dot w < 0$, so $c$ decreases from two.
When $c$ reaches one, donor~$0$ becomes free.
At this time, $\dot c \le 0$, so $\eta w \ge -\Gamma$.
Since $\dot w \le 2$, this takes at least the time $\Gamma / (2 \eta)$.
Thus if $\eta$ is small, then $u$ and $v_2$ are close to zero and $\dot w = 1 - v_2$ is close to one, whereas $\dot c \ge -\Gamma$ since $w \le 0$.
As in the previous transition, it follows that $\rho_1 \dot w + \dot c > 0$ at this time, so $\dot w$ stays positive and $c$ continues to decrease.
Hence $\eta w$ increases to $a_0$, and $c$ decreases to zero.

Since $d_1 = \theta / \eta < a_0 / \eta$, the sum $u + w$ later reaches $d_1$, and at this time donor~$1$ becomes free.
From then on, $g = u + w - d_1$ satisfies
\[
    \dot g = w + c - d_1 - (1 + a_1) g .
\]
At the beginning, $w$ is close to $d_1$ since $u$ is close to zero.
As long as $w \le d_1$, $\dot c \le 0$ implies that $c \ge (a_0 - \theta) / (\Gamma + a_0)$, and after that we still have $c > 0$.
Thus $w + c - d_1$ is always positive.
It follows that $g > 0$, i.e., $\phi_1 < 0$, so donor~$1$ stays free.
In the whole transition, $u \le 2$ since $v_1 \le 0$ and $v_2 \le 2$.
Hence $\phi_2 \ge d_2 - 2 = 2 / a_2$, and the constraint of donor~$2$ continues to bind.
Thus $z$ converges to the stationary value for $P_0$.

\paragraph{The return map.}
We now fix $\eta$ so small that all statements above hold.
For each of the six transitions, we choose a finite time after which $z$ has less than the distance $\xi$ from the next stationary value and the distances of the constrained gifts from their endpoints sum to less than $\xi$.
For the transitions to $P_i$, we also choose this time such that $X_i$ and $K_{i + 1} - X_{i + 1}$ are larger than $2 D_*$, which is possible since both increase at rates that tend to positive numbers.

On these bounded intervals of time, the vector field is Lipschitz continuous with a constant that does not depend on $K$, and the constraints on gifts that are far from both endpoints do not matter.
Hence the same statements hold for all sufficiently small $\delta > 0$ and for all trajectories for which $z$ and the constrained gifts at the end of the previous long interval are within some distance $\rho > 0$ of the values that we assumed.
We fix such a $\delta$.
If $K$ is large, the long intervals last so long that at their ends these distances are less than $\rho / 2$.
Hence a trajectory that starts within this distance at the end of $S_0$ passes through all transitions and all long intervals and returns to the end of $S_0$, again within this distance.
In particular, $z$ stays bounded independently of $K$, as we required for the large donors.
We thus obtain a continuous return map on a set of profiles with $K_0 - X_0 = D_*$.

It remains to show that this map is a contraction.
Consider two trajectories whose profiles have the distance $\Delta$ at the beginning of a long interval, and compare them until the earlier one of their two ends of this interval.
Their values of $z$ and of the constrained gifts approach each other exponentially, at a rate that does not depend on $K$.
Since the rates of the free gifts are affine functions of $z$, the free gifts differ by at most $O(\Delta)$ at all times.
The interval ends when one of the free gifts reaches a prescribed value, and this gift changes at a rate that is bounded away from zero.
Hence the two trajectories end the interval at times that differ by $O(\Delta)$.
At these times, $z$ and the constrained gifts change at rates that are also exponentially small.
In $S_i$, donor $i$ is the only free donor, and at the end $X_i$ is the same for both trajectories.
Thus the distance between the profiles at which they end this interval is at most $O(e^{-c T} \Delta)$, where $c > 0$ does not depend on $K$ and the duration $T$ is of order $K$.
In the intervals $P_i$ and in the transitions, distances increase at most by a factor that does not depend on $K$.
Hence if $K$ is sufficiently large, the return map is a contraction.

Its fixed point gives a periodic orbit.
The orbit is not constant, since each $X_i$ gets close to both of its endpoints.
Since the trajectories cross the set with $K_0 - X_0 = D_*$ at a nonzero rate, the orbit attracts all trajectories that start sufficiently close to it.
Along the orbit, every donor's gifts to all of her projects are positive.
Indeed, each of these gifts is positive at some time, and by \eqref{eq:average}, a positive gift does not become zero.

\paragraph{Allowing all projects.}
So far, each donor can give only to some of the projects.
We now allow her to give to all of them.
For each additional project, we choose a decreasing affine marginal benefit that is positive but smaller than the smallest marginal benefit that she can have from any of her original projects.
Then her best responses never use the additional projects, and the orbit above is still a periodic orbit.

To show that it is attracting, let $m$ be the total amount that the donors give to additional projects, which decreases at least by a constant factor in each round.
For a nearby profile, consider the profile at which every donor moves these gifts to one of her original projects, where donor~$0$ uses project~$C$, so that $X_0$ does not change.
In one round, the distance between this modified profile and the fixed point of the return map changes in the same way as above up to an error of $O(m)$, since the dynamics are Lipschitz continuous.
Hence this distance plus a sufficiently large multiple of $m$ decreases by a constant factor in each round, and the orbit is attracting.
\end{proof}

\section{Prescribed Periodic Trajectories}\label{app:prescribed}

This section contains the proofs for \cref{sec:failure:prescribed}.

\subsection{Proof of Theorem~\ref{thm:social:sharp}}\label{app:social:sharp}

\begin{proof}
Players~1 and~2 are the slow players with speed one, and player~3 is the fast player with speed $R$.
Let $r = 1 / R$ and $d = 1 - r$.
Then the assumption of the theorem says that $\kappa > 1 + r / d^2$.
We first choose a periodic trajectory together with the best responses along it.
We then define utilities that depend on a number $m$ and on several linear and nonlinear maps, and we choose these such that the prescribed responses are optimal and the curvature of the utilities varies by less than the factor $\kappa$.

\paragraph{The actions.}
Every player chooses a trigonometric polynomial.
More precisely, let $E_N$ be the space spanned by the functions $\cos(k v)$ and $\sin(k v)$ with $1 \le k \le N$, where $v$ is a point on the circle and $N$ is a large number that we choose below.
We write $\int$ for the average of a function over the circle, $\langle X, Y \rangle = \int X Y$, and $\|\cdot\|$ for the corresponding norm.
Let $P$ be the orthogonal projection onto $E_N$, let $D$ be the derivative with respect to $v$, and let $\tau_\theta X(v) = X(v + \theta)$ be the translation by $\theta$.
If we translate the actions of all players by the same angle, neither the feasibility of the actions nor any utility will change.

\paragraph{The trajectory.}
Let $q$ be a smooth even function with $q(0) = q'(0) = 0$ and $0 \le q'' \le 1$ such that $q''$ is close in $L^1$ to the indicator function of $[-d, d]$.
This function will be a part of the slow players' costs.
Let $w_0$ be a smooth even function with support in $(-1, 1)$, integral zero, and $|w_0| \le 1$ that is close in $L^1$ to the function that is equal to $1$ on $[-1 / 2, 1 / 2]$ and to $-1$ on the rest of $[-1, 1]$.
The slow players' actions will be close to zero and their best responses close to $w_0(v / s)$ for a small $s > 0$.
Since $w_0$ is close to $1$ or $-1$ at most points of its support, the curvature $q''$ is then high on the first fraction $d = 1 - 1 / R$ of the way from their action to their best response and low on the rest, as in the worst case for \cref{thm:social:robust}.

Let
\[
    L = \frac{2 \int_{-1}^1 [q(w_0(v)) / r - w_0(v) q'(w_0(v))] \dd v}{\int_{-1}^1 w_0(v)^2 \dd v} .
\]
We can make this number arbitrarily close to $d^2 / r$, since $q(1)$ is close to $d - d^2 / 2$ and $q'(1)$ is close to $d$.
Hence we can fix $q$, $w_0$, and a small $\eps > 0$ such that
\begin{equation}\label{eq:sharp:choice}
    L > 4 \eps , \qquad 1 + \frac{1 + 4 \eps}{L - 4 \eps} < \kappa .
\end{equation}

Let $f$ be a smooth even function on the circle with mean zero and values in $[-\eps / 2, 1]$ that is equal to one near zero, and let $z$ be its odd primitive.
For small $s > 0$, let $w(v) = w_0(v / s)$ on $[-\pi, \pi]$, and let $\xi$ be its odd primitive.
Then $\xi$ is zero outside $[-s, s]$, and $z(v) = v$ on this interval.
So far, these functions are not in $E_N$.
We therefore replace $w$ and $f$ by their Fourier sums in $E_N$, and we change each cosine coefficient of $w$ by at most $e^{-N}$ such that none of them is zero.
We continue to use the symbols $w$, $f$, $\xi$, and $z$ for the approximations and their primitives.
If $N$ is large, they and any given number of their derivatives are close to those of the original functions.
In the following, we first choose $s$ sufficiently small, then $N$ sufficiently large, and finally a sufficiently large number $H$.

At time zero, the actions and the best responses of the three players are
\[
    \left(\frac\xi H , \frac\xi H , \frac zH\right)
    \qquad \text{and} \qquad
    \left(T, T, r f + \frac zH\right) , \qquad T = w + \frac\xi H ,
\]
and at time $t$, we translate all of these functions by $H t$.
Since $D \xi = w$ and $D z = f$, this is a trajectory of the dynamics with speeds $(1, 1, R)$ if these are indeed the best responses.

The slow players choose $X_1$ and $X_2$ from a large closed ball around zero in $E_N$.
The fast player chooses $Y \in E_N$ such that
\[
    -r \eps \le Y(v) \le r (1 + \eps) \qquad \text{for all } v .
\]
These sets are compact and convex, and by the bounds on $f$, all actions and responses above are in the interior if $H$ is large.

\paragraph{The utilities.}
Let $\ell = 2 \eps$ and $\rho = H^{-2}$, and let
\[
    Q(X, Y) = \frac\ell2 \|X\|^2 + \int \left(1 - \frac Yr\right) q(X) + \langle G(X), Y \rangle .
\]
We will choose a number $m > 0$, linear maps $A$ and $B$ on $E_N$ that commute with translations, where $A$ is skew-symmetric, and a smooth map $G : E_N \to E_N$ that commutes with translations and is zero near $0$ and near $\xi / H$.
For $i = 1, 2$ and $j = 3 - i$, the utilities are
\[
    \begin{aligned}
        u_i & = -\frac m2 \|X_i\|^2 + \frac m2 \langle X_i, X_j \rangle - Q(X_i, Y) + \langle X_i, A X_j + B Y \rangle , \\
        u_3 & = \frac m2 \|X_1 - X_2\|^2 + \sum_{i = 1}^2 [Q(X_i, Y) - \langle X_i, B Y \rangle] - \frac\rho2 \|Y\|^2 .
    \end{aligned}
\]
Since $A$ is skew-symmetric, their sum is $-\rho \|Y\|^2 / 2$, which is concave.
The utilities of the slow players are affine in the other players' actions.
The values of $1 - Y / r$ are between $-\eps$ and $1 + \eps$.
Hence if
\begin{equation}\label{eq:sharp:curvature}
    \sup_X \|G''(X)\| \, \sup_Y \|Y\| \le \eps ,
\end{equation}
then the second derivative of $Q$ with respect to $X$ is between zero and $1 + 4 \eps$ times the identity.
In this case, $u_3$ is convex in $(X_1, X_2)$, so the game is socially concave.
Moreover, the curvature of a slow player's utility in her own action is between $m$ and $m + 1 + 4 \eps$, and that of the fast player's utility is $\rho$.
By \eqref{eq:sharp:choice}, it therefore suffices to choose $m$ close to $L - 4 \eps$ and $G$ such that \eqref{eq:sharp:curvature} holds.

\paragraph{The first-order conditions.}
Since all maps commute with translations, we need to check the first-order conditions only at time zero.
Let $A$ and $B$ be the linear maps with
\[
    \begin{aligned}
        B^* \xi & = -\frac Hr P q\left(\frac\xi H\right) - \frac\rho2 (H r f + z) , \\
        A \xi & = H [(m + \ell) w + P q'(w)] .
    \end{aligned}
\]
To see that they exist, consider the two-dimensional space spanned by $\cos(k v)$ and $\sin(k v)$ for some $k$.
On this space, the linear maps that commute with translations are the multiples of rotations.
Since $w$ is even and has no zero coefficients, the component of $\xi$ in each of these spaces is a nonzero multiple of $\sin(k v)$.
Hence we can choose $B$ as required, and since the right-hand side of the second equation is even, we can choose $A$ as a multiple of the rotation by $90$ degrees on each of these spaces, which makes it skew-symmetric.
For a given $N$, we have $\|B\| = O(1 / H)$, since $q(0) = q'(0) = 0$.

For the fast player, the choice of $B$ makes the gradient of $u_3$ with respect to $Y$ zero at $r f + z / H$, since $G(\xi / H) = 0$.
For a slow player, we insert the formula for $A \xi$ into the first-order condition at $T$ and multiply by $H$.
Then the condition becomes
\begin{equation}\label{eq:sharp:error}
    G'(T)^* z = -\mathcal E , \qquad
    \mathcal E = \left(\frac m2 + \ell\right) \xi + H P[q'(T) - q'(w)] - \frac1r P[z q'(T)] - B z .
\end{equation}
The map $G$ will be zero at all translates of $T$, so its derivative at $T$ in the direction $D T$ is zero.
Hence \eqref{eq:sharp:error} requires that $\mathcal E$ is orthogonal to $D T$.
We choose $m$ such that this is true.
This determines $m$, since $\langle D T, \xi \rangle = -\|w\|^2 \ne 0$.

\paragraph{The value of $m$.}
We claim that for a given $s$, $m$ tends to $L - 4 \eps$ if first $H$ and then $N$ tends to infinity.
In this limit, $D T$ becomes $D w$ and $\mathcal E$ becomes
\[
    \mathcal E_0 = \left(\frac m2 + \ell\right) \xi + q''(w) \xi - \frac{z q'(w)}{r} ,
\]
where $w$, $f$, $\xi$, and $z$ are now the original functions.
Here the projection $P$ has no effect in the limit, since these functions are odd and hence have mean zero.
The functions and any given number of their derivatives converge in $L^2$.
Indeed, for a given $N$, we can expand $\mathcal E$ in powers of $1 / H$, and then we use that the Fourier sums converge with all derivatives and that $\|D^j P h\| \le \|D^j h\|$ for every smooth function $h$.
Integrating by parts, we obtain
\[
    \langle D w, \mathcal E_0 \rangle
    = -\left(\frac m2 + \ell\right) \|w\|^2 - \int w q'(w) + \frac1r \int f q(w) .
\]
Since $f = 1$ on the support of $w$, this expression is zero if and only if $m = L - 2 \ell = L - 4 \eps$, which proves the claim.

\paragraph{The map $G$.}
It remains to choose $G$ such that \eqref{eq:sharp:error} holds and $G''$ is small.
We define $G$ in a neighborhood of the curve that consists of the translates $T_\theta = \tau_\theta T$, and we let it be zero elsewhere.
If $\mathcal E$ is orthogonal to $D T$, it suffices that $G$ has the right derivative in the directions orthogonal to the curve.

We first show that for some constant $c > 0$ and all small $s$, every $X$ whose distance from the curve is less than $c \sqrt s$ has a unique nearest point $T_{\theta(X)}$ on the curve, which depends smoothly on $X$.
The original function $w$ is obtained from $w_0$ by rescaling, and this gives
\begin{equation}\label{eq:sharp:tube}
    \|T_\theta - T\| \ge c_0 \sqrt s \min\left\{1, \frac{|\theta|}{s}\right\} , \qquad
    \|D^j T\| = O(s^{1/2 - j}) \quad (0 \le j \le 3)
\end{equation}
for $|\theta| \le \pi$ and a constant $c_0 > 0$ if $N$ and $H$ are sufficiently large.
For the first bound, we use that translates of the rescaled function by at least two have disjoint supports, that the distance between any two different translates is positive, and that this distance divided by the translation has a positive limit at zero.
Hence if $T_\theta$ and $T_{\theta'}$ both have a distance of less than $c \sqrt s$ from $X$, then $|\theta - \theta'| = O(c s)$.
For all angles between them, the distance from $X$ is $O(c \sqrt s)$, and the second derivative of $\|X - T_\theta\|^2 / 2$ with respect to $\theta$ is
\[
    \|D T\|^2 - \langle X - T_\theta, D^2 T_\theta \rangle \ge \frac{c_1}{s}
\]
for a constant $c_1 > 0$ if $c$ is small, since $\|D T\|^2$ is at least a constant times $1 / s$.
Thus the nearest point is unique, and it depends smoothly on $X$ by the implicit function theorem.
If $c$ is small, this neighborhood of the curve also does not contain $0$ or $\xi / H$, since $\|T\|$ is at least a constant times $\sqrt s$.

Let $n = X - T_{\theta(X)}$ in this neighborhood, and let $\chi$ be a smooth function that is equal to one near zero and equal to zero on $[3 / 4, \infty)$.
We define
\[
    G(X) = -\chi\left(\frac{\|n\|^2}{c^2 s}\right) \frac{\langle \tau_{\theta(X)} \mathcal E, n \rangle}{\|z\|^2} \, \tau_{\theta(X)} z ,
\]
and we let $G$ be zero outside the neighborhood.
This map commutes with translations.
At $X = T$, the derivative of $n$ is the orthogonal projection onto the complement of $D T$.
Since $\mathcal E$ is orthogonal to $D T$, this gives \eqref{eq:sharp:error}.

\paragraph{The bound on $G''$.}
We show that $\sup_X \|G''(X)\| = O(s)$.
We have $\langle n, D T_{\theta(X)} \rangle = 0$.
If we differentiate this equation twice and use \eqref{eq:sharp:tube} and the lower bound $c_1 / s$ above, we get
\[
    \|\theta'\| = O(\sqrt s) , \qquad \|\theta''\| = O(1) , \qquad
    \|n'\| = O(1) , \qquad \|n''\| = O(s^{-1/2}) .
\]
The function $\xi$ is $s$ times a given function of $v / s$, and $z(v) = v$ on its support.
Hence $\|D^j \mathcal E_0\| = O(s^{3/2 - j})$ for $0 \le j \le 2$, and the same is true for $\mathcal E$ if $N$ and then $H$ are sufficiently large for the given $s$.
By the chain rule, $\langle \tau_{\theta(X)} \mathcal E, n \rangle$ and its first two derivatives are $O(s^2)$, $O(s^{3/2})$, and $O(s)$, respectively.
The first two derivatives of the factor with $\chi$ are $O(s^{-1/2})$ and $O(s^{-1})$, and those of $\tau_{\theta(X)} z$ are bounded.
Finally, $\|z\|$ is bounded away from zero.
Therefore $G''$ is $O(s)$, and \eqref{eq:sharp:curvature} holds if $s$ is sufficiently small.

With these choices, all assumptions of \cref{thm:social:robust} except \eqref{eq:social:ratio} hold.
The utilities are strongly concave in the players' own actions, so the first-order conditions imply that the prescribed responses are the unique best responses.
Hence the dynamics with speeds $(1, 1, R)$ have a nonconstant periodic trajectory.
\end{proof}

\subsection{Proof of Theorem~\ref{thm:cycle:cubic}}\label{app:cubic}

We first construct a congestion game with an attracting periodic orbit, in which each user chooses a point in a polytope in $\R^5$ and her loads are affine functions of this point (\cref{app:cubic:path,app:cubic:stability}).
We then represent each coordinate of a user's action by a group of users who split their traffic between two paths, and we use congestion to enforce the relations between the coordinates approximately (\cref{app:cubic:split}).
Next, we arrange these paths in an acyclic network that has no other paths (\cref{app:cubic:paths}).
Up to this point, the network can depend on the ratio of the speeds.
Finally, we combine finitely many of these networks into one that works for all ratios (\cref{app:cubic:one}).
The program \texttt{cubic\_network.py} verifies the numerical values and inequalities in this proof in exact arithmetic (\cref{app:checks}).

\paragraph{Cubic delays and weights.}
Let $\ell(S) = S^3 / 3$.
On a resource with this delay, a user who sends $b$ units has the marginal cost
\[
    m(b, T) = \frac{T^3}{3} + b T^2 ,
\]
where $T$ is the total load including $b$.
We also use resources with a weight $\omega > 0$, on which we multiply all costs by $\omega$.
Since the costs are homogeneous of degree four in the loads, this is equivalent to multiplying all loads by $\omega^{1/4}$.
In the network, we will replace integer weights by chains of edges.

\paragraph{Equilibria and local stability.}
We use the following facts for all games in this proof.
In these games, different actions of a user give different loads.
Hence the marginal costs are strictly monotone by the proof of \cref{prop:loads}, and there is at most one equilibrium.
Let $\mathcal J$ be the Jacobian of the marginal costs, i.e., the matrix whose block in row $i$ and column $j$ is the derivative of $\nabla_i C_i$ with respect to $x_j$.
By \eqref{eq:aload:C1} with $g = 2$, the symmetric part of $\mathcal J$ is positive definite at every profile at which the total load is positive on every resource whose load can change.
Consider an equilibrium with this property at which all actions are in the interior of the action sets.
If we differentiate the first-order conditions $\nabla_i C_i(b_i, x_{-i}) = 0$, we see that the derivative of the dynamics at the equilibrium is $-D^{-1} \mathcal J$, where $D$ is the block-diagonal matrix with the blocks $\nabla_{ii}^2 C_i / a_i$.
It is similar to $-D^{-1/2} \mathcal J D^{-1/2}$, whose symmetric part is negative definite.
Hence all of its eigenvalues have negative real parts, and the equilibrium is locally exponentially attracting for all positive speeds.

The same facts hold for the game among some of the users in which the actions of all others are given.
If the equilibrium of this game is in the interior, it depends smoothly on the given actions by the implicit function theorem.

\paragraph{Slow and fast users.}
There are two groups of users, whom we call the slow and the fast users.
Their speeds are $1 / p$ and $1 / q$, where $p = 5$ and $0 < q \le q_0 = 1 / 800$.
Thus the ratio $p / q$ can be any number of at least $4000$.
We also consider the limit $q = 0$, in which the fast users always play the equilibrium of the game among themselves, given the slow users' current actions.
We call the resulting dynamics of the slow users the \emph{reduced dynamics}.
Here, a slow user still takes the fast users' current actions as given when she best responds.
We need this limit to find a single network for all sufficiently small $q > 0$.

\subsubsection{A Congestion Game with a Periodic Trajectory}\label{app:cubic:path}

In this and the next subsection, we prove the following lemma.

\begin{lemma}\label[lemma]{lem:cubic:game}
For every $q \in [0, q_0]$, there is a congestion game with finitely many resources, which have the delay $S^3 / 3$ and positive weights, such that every user chooses a point in a polytope and her load on each resource is an affine function of this point.
It has the following properties.
\begin{enumerate}[label=(\roman*)]
    \item On each resource, a user's load is either zero for all of her actions or positive for all of them, and different actions give different loads.
    \item There is a Nash equilibrium in the interior of the polytopes.
    \item If $q > 0$, the dynamics have a hyperbolic attracting periodic orbit. If $q = 0$, the reduced dynamics have a hyperbolic attracting periodic orbit. In both cases, the actions and best responses of all users along the orbit are in the interior of the polytopes.
\end{enumerate}
\end{lemma}

\paragraph{The prescribed trajectory.}
There are $N$ slow and $N$ fast users.
We write $p_s = p$ and $p_f = q$.
An action consists of two complex numbers $z_1$ and $z_2$ and a real number $r$, i.e., of five real coordinates.
All users in the same group will choose the same action.
At time $t$, the action and the best response of a user in group $i \in \{s, f\}$ have $r = 0$ and
\begin{equation}\label{eq:cubic:path}
    z_k = \frac{e^{\ii k t}}{1 + \ii k p_i}
    \qquad \text{and} \qquad
    z_k = e^{\ii k t}
    \qquad (k = 1, 2) ,
\end{equation}
respectively.
The difference between the second and the first expression is $p_i$ times the derivative of the first, as the dynamics require.
If $q = 0$, the two expressions are equal for the fast users.
We need the coordinate $r$ only for the equilibrium in part~(ii) of the lemma.

\paragraph{The loads.}
We have to choose the resources such that the responses in \eqref{eq:cubic:path} are optimal.
To describe a user's load on a resource, we specify her load $x(t)$ at the current action in \eqref{eq:cubic:path}, which is a trigonometric polynomial of degree at most two, and the coefficient of $r$.
This determines the load as an affine function of the five coordinates, since the real and imaginary parts of the current values of $z_1$ and $z_2$ are linearly independent combinations of $\cos t$, $\sin t$, $\cos 2 t$, and $\sin 2 t$.
At her best response, a user in group $i$ then has the load $x(t) + p_i x'(t)$.

\paragraph{Averaging over permutations and shifts.}
Each resource that we describe below stands for a collection of resources.
We include all resources that we obtain by permuting the users within each group and by shifting the loads in time by multiples of $2 \pi / 9$, and we divide the weight of the original resource equally among them.
As a result, all users in a group have the same costs.
Moreover, the costs do not change if all users multiply $z_1$ by $e^{\ii \theta}$ and $z_2$ by $e^{2 \ii \theta}$ for some angle $\theta$.
Indeed, the cost of a user is a polynomial of degree four in the loads and thus a trigonometric polynomial of degree at most eight in the shift, so its average over the nine shifts is equal to its average over all shifts.

\paragraph{The optimality conditions.}
Let $\langle \cdot \rangle$ denote the average over a period.
On a given resource, let $x_j$ and $b_j$ be the loads of user $j$ at her current action and at her best response, and let $T_j = \sum_l x_l + b_j - x_j$.
For each group $i$, let
\[
    M_i(h) = \sum_{j \text{ in group } i} \langle m(b_j(t), T_j(t)) \, x_j(t + h) \rangle ,
\]
where we also sum over the resources with their weights.
Consider a user in group $i$ at her prescribed best response at time $t$, and suppose that she changes it in the direction of the difference between her actions in \eqref{eq:cubic:path} at the times $t + h$ and $t$.
Because of the averaging, the derivative of her cost is $[M_i(h) - M_i(0)] / N$.
As $h$ varies, these directions span all changes in $z_1$ and $z_2$.
Hence the first-order conditions for these coordinates hold if and only if $M_s$ and $M_f$ are constant.
Each of them is a trigonometric polynomial of degree at most two, so we have to cancel four coefficients for each group.
Constant terms do not matter, and we omit them from now on.
We will treat the first-order condition for $r$ separately.

\paragraph{The main resource.}
On the main resource, one slow user sends $x$ and all fast users together send $y$, where
\[
    x = 15 + 3 \sin t + \sin 2 t , \qquad
    y = 7 - 5 \sin t - 3 \sin 2 t .
\]
The coefficient of $r$ is $1$ for this slow user and $-1 / N$ for each fast user, and the fast users divide $y$ equally.
The other slow users do not use this resource.
All further resources only ensure that the best responses are optimal, that the orbit is attracting, and that there is an interior equilibrium.

At the best responses, the slow user has the load $b = x + p x'$, and each fast user has the load $(y + q y') / N$.
To show that these loads are positive, let $z = \tan(t / 2)$ and multiply $b$ and $800 y + y'$ by $(1 + z^2)^2$.
This gives the quadratic forms in $(1, z, z^2)$ with the matrices
\[
    \begin{pmatrix} 40 & 5 & -35 / 2 \\ 5 & 5 & 1 \\ -35 / 2 & 1 & 10 \end{pmatrix}
    \qquad \text{and} \qquad
    \begin{pmatrix} 5589 & -8800 & -2400 \\ -8800 & 16036 & 800 \\ -2400 & 800 & 5599 \end{pmatrix} ,
\]
which are positive definite.
Thus $b$ and $y + q_0 y'$ are positive.
By \eqref{eq:average}, $x$ is a weighted average of past values of $b$, and $y$ is a weighted average of past values of $y + q_0 y'$, so they are positive as well.
Finally, $y + q y'$ is a convex combination of $y$ and $y + q_0 y'$.

Let $S = x + y$, $T = b + y$, and $m_s = m(b, T)$.
As $N$ tends to infinity, the load of each single fast user tends to zero, so her marginal cost tends to $\ell(S)$.
Hence the contribution of the main resource to $M_s + M_f$ tends to
\[
    \langle m_s(t) \, x(t + h) + \ell(S(t)) \, y(t + h) \rangle
    = \sum_{k = 1}^2 (A_k \cos k h + B_k \sin k h) ,
\]
where
\[
    (A_1, B_1) = \left(-\frac{5261}{8}, 64178\right) , \qquad
    (A_2, B_2) = \left(-\frac{677}{4}, \frac{62145}{4}\right) .
\]
Below, we use that $-A_k > 4 q_0 k B_k > 0$ for both $k$.

\paragraph{Canceling the sum.}
We first make $M_s + M_f$ constant by adding resources that only one of the two groups uses.
Let $k \in \{1, 2\}$, let $f(t) = \alpha \cos k t + \beta \sin k t$, and let $\mu > 0$ be small.
Suppose that the users in group $i$ together send $1 + \mu^2 \cos k t$, that one of them sends $1 - \mu + \mu^2 f(t)$, and that the others divide the rest equally.
For small $\mu$, all loads are positive, also at the best responses.
We give this resource the weight $\mu^{-4}$.
If first $N$ tends to infinity and then $\mu$ to zero, its contribution to $M_i$ tends to
\begin{equation}\label{eq:cubic:pair}
    \frac{(1 + \alpha)^2 + \beta^2}{2} \cos k h
    + \big[\beta + 2 p_i k (\alpha^2 + \beta^2)\big] \sin k h .
\end{equation}
Indeed, if we divide the marginal costs by $\mu^2$, then up to constants they tend to $3 \cos k t + f(t) + 4 p_i f'(t)$ for the first user and to $\cos k t$ for the others.
We multiply these functions by $f(t + h)$ and by $\cos k (t + h) - f(t + h)$, respectively, and take the average over $t$.

Let $\nu = 4 q_0 k$ and $g_k = -A_k / (4 q_0 k^2)$.
For each $k$, we use two resources of this form for the fast users, with
\[
    f(t) = \frac{-\cos k t \pm \nu \sin k t}{1 + \nu^2} ,
\]
and one for the slow users, with $f(t) = -\cos k t$.
By \eqref{eq:cubic:pair}, their contributions are
\[
    \frac{(\nu^2 / 2) \cos k h + (2 q k \pm \nu) \sin k h}{1 + \nu^2}
    \qquad \text{and} \qquad
    2 p k \sin k h .
\]
We multiply the weights of the two resources for the fast users by positive factors $\omega_+$ and $\omega_-$ with
\[
    \omega_+ + \omega_- = -\frac{2 A_k (1 + \nu^2)}{\nu^2} , \qquad
    \omega_+ - \omega_- = -\frac{(B_k + k g_k) (1 + \nu^2)}{\nu} .
\]
They exist, since $0 < B_k < -A_k / \nu = k g_k$.
We multiply the weight of the resource for the slow users by $(1 - q / q_0) g_k / (2 p)$, and we omit this resource if $q = q_0$.
A direct calculation shows that the three contributions then add up to $-A_k \cos k h - B_k \sin k h$, as required.
We could do without the resource for the slow users, but it makes the stability calculation in \cref{app:cubic:stability} independent of $q$.

\paragraph{Shifting terms between the groups.}
It remains to make $M_s$ and $M_f$ individually constant.
Let $\theta > 0$ be small, let $\delta > 0$ be much smaller, and let $Q$ be one of the functions $\pm \cos k t$ and $\pm \sin k t$.
Consider a resource with the weight $2 / (\theta \delta)$ on which the slow users together send $1 / 2 + \theta Q(t) + (\delta / 2) \cos k t$ and the fast users together send $1 / 2 - \theta Q(t) + (\delta / 2) \cos k t$, where each group divides its load equally.
As $N$ tends to infinity, all marginal costs tend to $\ell(1 + \delta \cos k t) = 1 / 3 + \delta \cos k t + O(\delta^2)$.
Since $2 \langle \cos (k t) \, Q(t + h) \rangle = Q(h)$, the contributions to $M_s$ and $M_f$ tend to $Q(h)$ and $-Q(h)$ if then $\delta$ tends to zero.
Hence we can cancel the remaining terms with nonnegative multiples of these resources.
We can also make all of these multiples positive, since we can add the same number to the multiples for $Q$ and $-Q$.

\paragraph{Connecting the groups.}
The next resources will ensure that differences between the actions of the two groups disappear quickly.
Let $W > 0$ be large.
\begin{itemize}
    \item For $k = 1, 2$, we use a resource with the weight $2 W / \theta^2$ on which the slow users together send $1 / 2 + \theta \cos k t$ and the fast users together send $1 / 2 - \theta \cos k t$.
    \item We use two resources with the weight $W / (2 \theta^2)$, one for each choice of the sign, on which the slow users together send $1 / 2 \pm \theta r_s$ and the fast users together send $1 / 2 \mp \theta r_f$. Here $r_s$ and $r_f$ are the averages of the coordinates $r$ in the two groups.
\end{itemize}
Each group divides its load equally, except that a user's load depends on her own coordinate $r$ instead of the average.
Along the prescribed trajectory, the total load on these resources is constant, so in the limit of large $N$, they do not contribute to $M_s$ and $M_f$.
The derivatives of the costs with respect to $r$ cancel for the two signs.

\paragraph{An interior equilibrium.}
For each group $i$, let $h_i$ be the sum of the derivatives of its users' costs with respect to their own coordinates $r$ at the prescribed best responses.
In the limit of large $N$, only the main resource contributes, and $h_s = \langle m_s \rangle$ and $h_f = -\langle \ell(S) \rangle$.
We cancel these derivatives with two resources for each group that only one of its members uses.
Let $L > 0$ be large and $\tau > 0$ small, and let $\sigma_i \in \{1, -1\}$ be the sign of $-h_i - L \tau^3$.
On the two resources, the user has the loads $\tau + r$ and $1 + \sigma_i \tau r$, and their weights are $3 L / 4$ and $3 |h_i + L \tau^3| / (4 \tau)$.
If all users in the group choose the same $r$, they contribute
\[
    P_i(r) = L (\tau + r)^3 - (h_i + L \tau^3) (1 + \sigma_i \tau r)^3
\]
to the sum of the derivatives.
Since $P_i(0) = -h_i$, the first-order conditions for $r$ hold at the prescribed best responses.

We now look for an equilibrium at which $z_1 = z_2 = 0$ for all users and all users in group $i$ choose the same number $r_i$.
By the symmetry under rotations, the derivatives of the costs with respect to $z_1$ and $z_2$ are zero at all profiles of this form, so we only need the first-order conditions for $r$.
At these profiles, the loads on the main resource are $15 + r_s$ and $7 - r_f$.

Suppose first that $r_s = r_f = r$.
In the limit of large $N$, the two resources above that depend on $r_s$ and $r_f$ then do not contribute, and the sum of the derivatives with respect to $r$ over all users is
\[
    22^2 \cdot (15 + r) + P_s(r) + P_f(r) .
\]
It is strictly increasing for $r \ge 0$.
At $r = 0$, it is equal to $22^2 \cdot 15 - \langle m_s \rangle + \langle \ell(S) \rangle = -30613 / 2$.
Let $r_+ > 0$ be smaller than the minimum of $y + q y'$, so that the fast users' loads on the main resource remain positive for $r \le r_+$.
If $L$ is large and then $\tau$ is small, the sum is positive at $r_+$ because of the terms with $L$.
Hence it is zero for some $r_* \in (0, r_+)$.

If $r_s$ and $r_f$ are different, the two resources that depend on them contribute $W \phi(r_s - r_f)$ for the slow users and $-W \phi(r_s - r_f)$ for the fast users, where
\[
    \phi(u) = \frac{\ell(1 + \theta u) - \ell(1 - \theta u)}{2 \theta} , \qquad
    \phi(0) = 0 , \qquad \phi'(0) = 1 .
\]
Consider the two equations in which the sum over all users is zero and the sum over the slow users, divided by $W$, is zero.
As $W$ tends to infinity, the second equation becomes $\phi(r_s - r_f) = 0$.
In this limit, $r_s = r_f = r_*$ is a solution with a nonsingular derivative.
Hence there is also a solution close to it if first $W$ and then $N$ is sufficiently large.

\paragraph{The choice of the parameters.}
We choose the parameters in the following order.
We first fix $\theta$ and $r_+$, then we choose $L$ large, then $\tau$, $\mu$, and $\delta$ small, then $W$ large, and finally $N$ large.
For given parameters, the condition that $M_s$ and $M_f$ are constant is a system of eight linear equations for the weights.
In the limit, it has a solution with positive weights, and we can change the eight left-hand sides independently by changing the weights.
Indeed, for each $k$, the two resources for the fast users change both coefficients of $M_s + M_f$ independently, and the resources with $Q$ shift both coefficients between the groups.
Moreover, the limit of the equations for large $N$ does not depend on $W$.
Hence for suitable parameters, there are positive weights for which $M_s$ and $M_f$ are exactly constant.
We then define the resources with the loads $\tau + r$ and $1 + \sigma_i \tau r$ with the resulting values of $h_i$.
The equilibrium above does not depend on the weights in the linear system, since they belong to resources on which the loads do not depend on $r$.

\paragraph{The action sets.}
Each user chooses $(z_1, z_2)$ from a polytope whose interior contains the convex hull of the curve of her best responses, and she chooses $r$ from the interval $[-r_-, r_+]$ with a small $r_- \in (0, \tau)$.
If the polytope is close to the convex hull and $r_-$ is small, then every load that is not identically zero is positive for all actions.
The interior of the polytope contains the current actions, since they are weighted averages of past best responses, and also zero, which is the average of the best responses over a period.
Different actions of a user give different loads.
Indeed, $r$ determines the load $\tau + r$, and for given $r$, the loads on the main resource and its shifts determine $z_1$ and $z_2$.

This proves parts~(i) and~(ii) of \cref{lem:cubic:game}.
Since the costs are strictly convex in the users' own actions, the first-order conditions also imply that the prescribed responses are the unique best responses.
Hence for $q > 0$, \eqref{eq:cubic:path} is a trajectory of the dynamics.
If $q = 0$, the fast users' actions are best responses to the current profile, so they form the equilibrium given the slow users' actions, and the slow users' actions are a trajectory of the reduced dynamics.

\subsubsection{Stability of the Periodic Orbit}\label{app:cubic:stability}

It remains to prove that the periodic orbit in \eqref{eq:cubic:path} is hyperbolic and attracting if the parameters are suitable.
We linearize the dynamics along the orbit.
We first assume that all users in the same group change their actions in the same way, and we consider differences within the groups at the end.
We refer to the additional resources in \cref{app:cubic:path} by their parameters.
Those with $\mu$ cancel the sum $M_s + M_f$, those with $\delta$ shift terms between the groups, those with $W$ connect the groups, and those with $\tau$ cancel the derivatives with respect to $r$.

\paragraph{Rotating coordinates.}
We divide the changes in $z_1$ and $z_2$ by the respective values in \eqref{eq:cubic:path}, separately for the actions and the best responses.
We obtain two complex numbers and the change in $r$, and we write their real coordinates as a vector $v_i \in \R^5$ for the actions and $w_i \in \R^5$ for the best responses of group $i$.
By the symmetry under rotations, the linearized dynamics have constant coefficients in these coordinates.

Suppose that the current load of a user on some resource is $x_0 + x_1(t) + x_2(t)$, where $x_k$ is a combination of $\cos k t$ and $\sin k t$, and that the coefficient of $r$ is $c$.
Let
\[
    X = \left(x_1, x_1', x_2, \frac{x_2'}{2}, c\right)^\top , \qquad
    R_i = \begin{pmatrix} R_{i1} & & \\ & R_{i2} & \\ & & 1 \end{pmatrix} , \qquad
    R_{ik} = \begin{pmatrix} 1 & k p_i \\ -k p_i & 1 \end{pmatrix} .
\]
Then her load changes by $X^\top v_i$ at her current action and by $(R_i X)^\top w_i$ at her best response.
Moreover, the equation $p_i \dot x = b - x$ becomes $p_i \dot v_i = R_i^\top (w_i - v_i)$.

If we differentiate the first-order conditions and add them over the users in group $i$, we get
\[
    H_i w_i + \sum_j L_{ij} v_j = 0 .
\]
Here $H_i$ is the sum of the Hessians of the users' costs in their own actions, and $L_{ij}$ describes the effect of the current loads of the other users, also if $i = j$.
We insert this in the dynamics and multiply by $R_i^{-1} H_i R_i^{-\top}$ to obtain
\begin{equation}\label{eq:cubic:pencil}
    G_i \dot v_i + \sum_j J_{ij} v_j = 0 , \qquad
    G_i = p_i R_i^{-1} H_i R_i^{-\top} , \qquad
    J_{ij} = R_i^{-1} (\mathbf 1_{i = j} H_i + L_{ij}) .
\end{equation}
Every resource contributes to these matrices as follows.
Let $X_j$ be the vector $X$ for user $j$, and let $D_j$ and $F_j$ be the derivatives of her marginal cost at her best response with respect to her own load and with respect to the other users' loads.
Then a user $j$ in group $i$ contributes $p_i \langle D_j X_j X_j^\top \rangle$ to $G_i$ and $\langle D_j X_j (R_i X_j)^\top \rangle$ to $J_{ii}$, and together with another user $l$ in group $i'$, she contributes $\langle F_j X_j X_l^\top \rangle$ to $J_{i i'}$.

\paragraph{The two groups stay close together.}
In the limit of large $N$, the resources with $W$ add exactly $W (v_s - v_f)$ to the equation for $v_s$ and $W (v_f - v_s)$ to the equation for $v_f$.
Indeed, the load of each user on these resources is of order $1 / N$, so in the limit only the terms with $F_j = \ell'(1) = 1$ contribute.
The averages of the squares of $\cos k t$ and $\sin k t$ are $1 / 2$, and the terms with $r_s$ and $r_f$ appear for both signs.
All other contributions have limits that do not depend on $W$.

First let $q > 0$.
Then $G_s$ and $G_f$ are positive definite for given values of the other parameters.
For the slow users, this follows from the main resource, and for the fast users, it follows from the resources with $\mu$ and those with $\tau$.
Let $G = G_s + G_f$, and let $J$ be the sum of the four matrices $J_{ij}$ without the resources with $W$.
We show that for large $W$, the difference $v_s - v_f$ decays quickly and the common value $v = v_s = v_f$ approximately satisfies $G \dot v + J v = 0$.

An eigenvalue $\zeta$ of the linearized dynamics satisfies $\zeta G_i v_i + \sum_j J_{ij} v_j = 0$ for both $i$ and some vector $(v_s, v_f) \neq 0$.
We write this system of ten equations in the coordinates $(v_s + v_f) / \sqrt 2$ and $(v_s - v_f) / \sqrt 2$.
If $\zeta$ is bounded, the block of the matrix for the second coordinate is $2 W I + O(1)$, and the Schur complement of this block tends to $(\zeta G + J) / 2$.
Hence the determinant divided by $(2 W)^5$ converges to a constant times $\det(\zeta G + J)$, uniformly for $\zeta$ in compact sets.
This is a polynomial of degree five in $\zeta$, so five of the eigenvalues converge to its zeros.
The other five eigenvalues have negative real parts of order $W$.
To see this, we divide the linearized dynamics by $W$ and let $W$ tend to infinity.
The limiting matrix is
\[
    -\begin{pmatrix} G_s^{-1} & 0 \\ 0 & G_f^{-1} \end{pmatrix}
    \begin{pmatrix} I & -I \\ -I & I \end{pmatrix} ,
\]
which is similar to a negative semidefinite matrix of rank five.

Now let $q = 0$.
Then $G_f = 0$, and the second equation in \eqref{eq:cubic:pencil} describes how the equilibrium of the fast users depends on the slow users' actions.
It has the form $W (v_f - v_s) + O(1) v_s + O(1) v_f = 0$, so $v_f = v_s + O(1 / W) v_s$.
If we add the two equations, we see that the five eigenvalues of the reduced dynamics also converge to the zeros of $\det(\zeta G + J)$.

\paragraph{The limits of $G$ and $J$.}
We now let $\tau$, $\mu$, and $\delta$ tend to zero.
Let $X$ and $Y$ be the vectors defined above for the loads $x$ and $y$ on the main resource, with the last entries $1$ and $-1$, and let
\[
    D = 2 T^2 + 2 b T , \qquad F = T^2 + 2 b T
\]
be the derivatives of the slow user's marginal cost with respect to her own load and the other loads.
Then $G$ and $J$ tend to
\[
    \begin{aligned}
        G & = p \langle D X X^\top \rangle + \diag(g_1, g_1, g_2, g_2, 0) , \\
        J & = \big\langle D X (R_s X)^\top + F X Y^\top + S^2 Y (X + Y)^\top \big\rangle
        - \begin{pmatrix} \mathcal A_1 & & \\ & \mathcal A_2 & \\ & & 0 \end{pmatrix} , \qquad
        \mathcal A_k = \begin{pmatrix} A_k & -B_k \\ B_k & A_k \end{pmatrix} .
    \end{aligned}
\]
To see this, note that $J v$ describes how the first-order conditions change if we change the actions and the best responses of all users by the same vector $v = v_s = v_f = w_s = w_f$.
The different types of resources contribute as follows.
\begin{itemize}
    \item On the main resource, the slow user contributes the terms with $D$ and $F$. The fast users have small individual loads, so for them, only the derivative $\ell'(S) = S^2$ matters.
    \item On a resource with $\mu$ that group $i$ uses, the derivative $D_j$ for the first user tends to $4$, so the resource contributes $2 p_i (\alpha^2 + \beta^2)$ to the two diagonal entries of $G$ for the frequency $k$. With the weights chosen above, the resources of the fast users contribute $(q / q_0) g_k$ in total, and the resource of the slow users contributes $(1 - q / q_0) g_k$.
    \item If the limit \eqref{eq:cubic:pair} for such a resource is $\mathsf A \cos k h + \mathsf B \sin k h$, then it contributes the matrix $\begin{pmatrix} \mathsf A & -\mathsf B \\ \mathsf B & \mathsf A \end{pmatrix}$ to the block of $J$ for the frequency $k$. Indeed, a change in the first of the two coordinates for this frequency scales the oscillating parts of all loads and hence of the marginal costs, and a change in the second coordinate shifts them in time. For each $k$, the values of $\mathsf A$ and $\mathsf B$ for the three resources, multiplied by their weights, add up to $-A_k$ and $-B_k$.
    \item The resources with $\delta$ do not contribute in the limit. If $v_s = v_f$, then the total load on such a resource changes only by $O(\delta)$. The sum of the vectors $X_j$ over all users is also $O(\delta)$, while the weight is of order $1 / \delta$.
    \item The resources with $\tau$ contribute $P_i'(0)$ to $J$ and $p_i P_i'(0)$ to $G$, which tend to zero.
\end{itemize}

The matrix $G$ is positive definite, since $D > 0$ and the five entries of $X$ are linearly independent functions.
We have $g_1 = 131525$ and $g_2 = 16925 / 2$, and
\[
    \frac{\det(\zeta G + J)}{\det G}
    = \zeta (\zeta^4 + e_3 \zeta^3 + e_2 \zeta^2 + e_1 \zeta + e_0)
\]
with
\[
    0.19 < e_3 < 0.20 , \quad
    0.47 < e_2 < 0.48 , \quad
    0.034 < e_1 < 0.035 , \quad
    0.0015 < e_0 < 0.0016 .
\]
Since $e_1 e_2 e_3 > e_1^2 + e_0 e_3^2$, all zeros of the second factor have negative real parts by the Hurwitz criterion.
The zero $\zeta = 0$ corresponds to the direction of the orbit.
Since zero is an eigenvalue whenever \eqref{eq:cubic:path} is a trajectory, and not only in the limit, all other eigenvalues have negative real parts for suitable parameters.

\paragraph{Differences within a group.}
Finally, we consider changes in the actions of the users in group $i$ that sum to zero.
By the averaging over permutations, they do not affect the best responses in the other group.
Moreover, a change in the action of one user in group $i$ affects the best responses of all other users in this group in the same way.
If all of these users change their actions by $v_i$, the combined effect on a best response is $-H_i^{-1} L_{ii} v_i$, which is bounded as $N$ increases.
Hence the effect of a single user is $O(1 / N)$.
Since the changes sum to zero, the best response of each user therefore changes only by $O(1 / N)$ times the change of her own action.
Thus as $N$ tends to infinity, the dynamics of these changes tend to $p_i \dot v = -R_i^\top v$, which has the eigenvalues $-1 / p_i$ and $-1 / p_i \pm \ii k$ for $k = 1, 2$.
All of them have negative real parts.
If $q = 0$, we need this argument only for the slow users, since the equilibrium of the fast users does not respond to such changes to first order.

The change of coordinates has the same period $2 \pi$ as the orbit.
Hence the Floquet multipliers of the orbit are the numbers $e^{2 \pi \zeta}$ for all of these eigenvalues $\zeta$ except the zero eigenvalue for the direction of the orbit, and they have absolute value less than one.
This completes the proof of \cref{lem:cubic:game}.

\subsubsection{A Routing Game with Two Paths per User}\label{app:cubic:split}

We now represent every coordinate of a user's action by users who split their traffic between two paths.
In this subsection, we only describe which users share which edges, and we construct the network in \cref{app:cubic:paths}.
The resulting routing game has two time scales, since congestion quickly enforces the relations between the coordinates.
We use the following lemma, which we apply again in \cref{app:cubic:one} with the speed of the fast users.

\begin{lemma}\label[lemma]{lem:slowfast}
Let $f$, $g$, and $h$ be smooth functions, and consider the system
\begin{equation}\label{eq:slowfast}
    \dot y = f(y, z, \eps) , \qquad \eps \dot z = g(y, z, \eps)
\end{equation}
for small $\eps > 0$.
Suppose that $g(y, h(y), 0) = 0$ and that all eigenvalues of $\partial g / \partial z$ at $(y, h(y), 0)$ have negative real parts.
If the system $\dot y = f(y, h(y), 0)$ has a hyperbolic attracting periodic orbit $\Gamma$, then \eqref{eq:slowfast} has a hyperbolic attracting periodic orbit for every sufficiently small $\eps > 0$.
These orbits converge to $\{(y, h(y)) : y \in \Gamma\}$ as $\eps$ tends to zero.
\end{lemma}

Results of this type are standard in singular perturbation theory~\cite{fenichel1979geometric}.
We include a short proof.

\begin{proof}
We first simplify the system.
Let $A(y)$ be the derivative of $g$ with respect to $z$ at $(y, h(y), 0)$.
Since all its eigenvalues have negative real parts, the equation $P A + A^\top P = -I$ has a unique solution $P(y)$, which is positive definite and depends smoothly on $y$.
We replace $z$ by $w = P(y)^{1/2} (z - h(y))$.
The resulting system has the same form, since the terms from the derivatives of $P$ and $h$ have a factor $\eps$ in the second equation.
We use the same symbols $f$ and $g$ for the new functions.
Now $g(y, 0, 0) = 0$, and the symmetric part of $\partial g / \partial w$ at $(y, 0, 0)$ is $P^{-1/2} (P A + A^\top P) P^{-1/2} / 2 = -P^{-1} / 2$.
Hence there is a constant $c > 0$ such that for small $\eps$, the symmetric part of $\partial g / \partial w$ is at most $-c I$ in a neighborhood of $\Gamma \times \{0\}$.

\paragraph{Trajectories.}
We consider trajectories that start close to $\Gamma \times \{0\}$ on a time interval that is slightly longer than the period of $\Gamma$.
The bounds below are uniform over these starting points.
As long as a trajectory stays in the neighborhood, we have $\eps \ddt \|w\| \le -c \|w\| + O(\eps)$ and thus
\begin{equation}\label{eq:slowfast:w}
    \|w(t)\| \le e^{-c t / \eps} \|w(0)\| + O(\eps) .
\end{equation}
Hence the integral of $\|w\|$ over the time interval is $O(\eps)$, and by Gronwall's inequality, $y(t)$ differs only by $O(\eps)$ from the solution of $\dot y = f(y, 0, 0)$ with the same initial value.
In particular, the trajectory does not leave the neighborhood if $\|w(0)\|$ and $\eps$ are small.

\paragraph{Derivatives.}
Let $(u, v)$ be the derivative of $(y, w)$ with respect to the starting point in some direction of unit length.
Since $g(y, 0, 0) = 0$ for all $y$, we have $\partial g / \partial y = O(\|w\| + \eps)$, so
\begin{equation}\label{eq:slowfast:v}
    \|v(t)\| \le e^{-c t / \eps} \|v(0)\|
    + \frac1\eps \int_0^t e^{-c (t - s) / \eps} \, O(\|w(s)\| + \eps) \, \|u(s)\| \dd s .
\end{equation}
Since the integral of $\|w\| + \eps$ is $O(\eps)$, the integral of $\|v\|$ over the time interval is $O(\eps) (1 + \sup \|u\|)$.
The equation for $\dot u$ has bounded coefficients.
Hence by Gronwall's inequality, $\sup \|u\|$ is bounded, and $u$ differs only by $O(\eps)$ from the corresponding derivative for the system $\dot y = f(y, 0, 0)$.
For times $t$ that are bounded away from zero, we also have $v(t) = O(\eps)$.
To see this, we split the integral in \eqref{eq:slowfast:v} at $t / 2$ and use that $\|w(s)\| = O(\eps)$ for $s \ge t / 2$ by \eqref{eq:slowfast:w}.
The same is true for $\dot w(t)$.
Indeed, $(\dot y, \dot w)$ solves the same linear equations as $(u, v)$, $\dot y$ is bounded, and $\dot w(0) = O(1 / \eps)$, so the first term in \eqref{eq:slowfast:v} is still $O(\eps)$.

\paragraph{The return map.}
Consider starting points for which $y(0)$ is in a small cross-section of $\Gamma$ and $w(0)$ is small.
By the preceding estimates and the implicit function theorem, the time until $y$ returns to the cross-section converges to the return time for the system $\dot y = f(y, 0, 0)$, together with its derivative.
It follows that the return map of \eqref{eq:slowfast} converges to the map $(y, w) \mapsto (\varrho(y), 0)$, where $\varrho$ is the return map of $\Gamma$, and that its derivative also converges.
At the fixed point that belongs to $\Gamma$, the eigenvalues of the derivative of the limiting map are the Floquet multipliers of $\Gamma$ and zero.
Hence in a suitable norm, the limiting map is a contraction on a small ball around this fixed point and maps the ball into its interior.
The same is true for the return map of \eqref{eq:slowfast} if $\eps$ is sufficiently small.
Its fixed point gives the required periodic orbit.
\end{proof}

\paragraph{The constraints as equations.}
Consider a game from \cref{lem:cubic:game}.
We absorb the weights in the loads as explained at the beginning of \cref{app:cubic}.
We then approximate the polytopes and the affine functions by ones with rational coefficients, where we do not change loads that are identically zero.
If the approximation is sufficiently close, the properties in \cref{lem:cubic:game} remain true, since both the equilibrium and the hyperbolic periodic orbit persist.

Next, we describe the actions of a user $i$ by more variables.
We shift her five coordinates such that they are positive on her polytope.
We add a slack variable for each inequality that defines the polytope, and we add a variable for each of her loads that is not identically zero.
We call the latter her load variables.
Then her action is a vector $x_i$ with
\begin{equation}\label{eq:cubic:box}
    x_i \in [0, U]^{d_i} , \qquad A_i x_i = c_i ,
\end{equation}
where we choose an integer $U$ that is larger than all values of these variables.
Every equation contains a variable that appears in no other equation, so $A_i$ has full row rank.
After multiplying the equations by suitable numbers, all entries of $A_i$ and of $c_i / U$ are integers.
Along the periodic orbit and at the equilibrium, all actions and best responses are in the interior of the box $[0, U]^{d_i}$.

We also add small costs that make each user's cost strictly convex on the whole box.
Let $F(\xi) = \xi \ell(\xi)$, and let $\eta > 0$ be a small rational number.
If user $i$ chooses $y_i$ and the others choose $x_{-i}$, her cost is
\begin{equation}\label{eq:cubic:cost}
    C_i(y_i, x_{-i}) = \sum_e y_{ie} \, \ell\left(y_{ie} + \sum_{j \ne i} x_{je}\right)
    + \eta \sum_k [F(y_{ik}) + F(U - y_{ik})] .
\end{equation}
In the first sum, $e$ ranges over the resources that she uses, $y_{ie}$ is the corresponding load variable, and $j$ ranges over the other users of $e$.
In the second sum, $k$ ranges over all of her variables.
If $\eta$ is sufficiently small, the equilibrium and the periodic orbit persist again.
The important property of this cost is that it is a sum of functions of the individual variables of user $i$.
Only the equations $A_i x_i = c_i$ connect these variables.
The second derivative with respect to each variable is at least $2 \eta U^2$.

\paragraph{The users of the routing game.}
For each variable $x_{ik}$ of each user $i$, we introduce $K$ users with the speed of user $i$, whom we call the copies for this variable.
Each copy sends $U$ units of traffic, and she divides them between two paths, which we call her plus path and her minus path.
Her load on the plus path takes the role of $x_{ik}$.
We call a profile \emph{synchronized} if all copies for the same variable choose the same load on their plus paths.
Hence a synchronized profile is given by one point $x_i$ in each of the boxes, which does not need to satisfy the equations $A_i x_i = c_i$.

For each resource $e$, we use $K$ edges with weight one.
We number the copies for each variable from $1$ to $K$, and the $\kappa$th of these edges is on the plus path of the $\kappa$th copy for each load variable that belongs to $e$.
In addition, each path contains private edges, which no other path uses, with the total weight $\eta$.
At a synchronized profile, the costs on all of these edges for the copies for $x_{ik}$ are the terms in \eqref{eq:cubic:cost} that depend on $y_{ik}$.

\paragraph{Enforcing the equations.}
We now add edges that keep the equations approximately satisfied.
Consider one row of $A_i x_i = c_i$, which we write as $\sum_k d_k x_{ik} = c$, and let $\rho = \sum_k d_k x_{ik} - c$ be the error in this equation at a synchronized profile.
We add edges of two types, whose loads at a synchronized profile are $n (B + \rho)$ and $n (B - \rho)$ for a constant $B$ and a large integer $n$.
If $d_k > 0$, the copies for $x_{ik}$ will use edges of the first type on their plus paths and edges of the second type on their minus paths, and if $d_k < 0$, it is the other way around.
Thus if $\rho$ is positive, the edges of the first type have a larger delay, and all copies have an incentive to reduce $\rho$.
A single copy can change these loads only by a bounded amount, so if $n$ is large, she takes the delays on these edges as almost given.

We define the edges of the first type by a list of paths.
If $d_k > 0$, the list contains the plus path for $x_{ik}$ exactly $d_k$ times, and if $d_k < 0$, it contains the minus path for $x_{ik}$ exactly $|d_k|$ times.
For the second type, we exchange the plus and minus paths in this list.
We extend the lists by adding both the plus path and the minus path for some fixed variable of user $i$ several times.
Each such pair adds the constant $U$ to the load.
We add
\[
    L - \frac cU - \sum_{k : d_k < 0} |d_k|
    \qquad \text{and} \qquad
    L + \frac cU - \sum_{k : d_k > 0} d_k
\]
pairs to the two lists, where the integer $L$ is so large that these numbers are nonnegative for all equations of all users and that $B = L U$ is larger than $|\rho|$ for all points of the boxes.
Then the loads that correspond to the two lists are $B + \rho$ and $B - \rho$.
Finally, we repeat each list $n$ times.

If $K$ is sufficiently large, we can assign different copies to all paths in a list that belong to the same variable.
For each list, we use $K$ edges, which differ by cyclic shifts of the numbers of all copies.
Then every copy uses the same number of these edges as every other copy for the same variable, and no copy uses the same edge on both of her paths.
We let $n = M^2$ for a large integer $M$, and we give all of these edges the weight $M / n^4$.

At a synchronized profile, all copies for the same variable have the same costs.
Hence synchronized profiles remain synchronized.
For such a profile, let $\beta_i$ be the vector of the best responses of the copies for the variables of user $i$.
Let
\[
    \lambda_i = M \Psi(A_i x_i - c_i) , \qquad
    \Psi(\rho) = \ell(B + \rho) - \ell(B - \rho) ,
\]
where we apply $\Psi$ to every entry.
If the best responses are in the interior, then
\begin{equation}\label{eq:cubic:relax}
    \nabla_i C_i(\beta_i, x_{-i}) + A_i^\top \lambda_i + O\left(\frac1M\right) = 0 .
\end{equation}
Indeed, if a copy changes her load on an edge of the first type from $\xi$ to $\xi'$, then without the weight, her marginal cost on this edge becomes
\[
    m(\xi', n (B + \rho) + \xi' - \xi) = n^3 \ell(B + \rho) + O(n^2) .
\]
The same is true for the second type with $-\rho$ instead of $\rho$.
The added pairs cancel up to the error term, since they contain both paths of the same variable.
Hence if a copy for $x_{ik}$ shifts traffic from her minus path to her plus path, the edges of the two types contribute $d_k n \cdot n^3 [\ell(B + \rho) - \ell(B - \rho)] + O(n^3)$ to the derivative of her cost, without the weight.
Multiplying by $M / n^4$, we get $d_k M \Psi(\rho) + O(M / n)$, and $M / n = 1 / M$.
The error term is $1 / M$ times a polynomial in $1 / M$, the loads, and $\rho$, so it is smooth also at $1 / M = 0$.

Thus the copies respond as if user $i$ had the multipliers $\lambda_i$ for her equations.
These multipliers can be bounded only if the errors in the equations are of order $1 / M$.

\paragraph{The dynamics for large $M$.}
We first let $q > 0$.
Let $\eps = 1 / M$.
We describe the synchronized profiles by new coordinates.
For each user $i$, we write $x_i = \iota_i(y_i) + P_i \rho_i$, where $\iota_i$ is an affine parametrization of the solutions of $A_i x_i = c_i$, the matrix $P_i$ satisfies $A_i P_i = I$, and $\rho_i = A_i x_i - c_i$ is the vector of errors.
Since $\rho_i = \Psi^{-1}(\eps \lambda_i)$, we can use $y = (y_i)$ and $\lambda = (\lambda_i)$ as coordinates.
As long as the best responses are in the interior, \eqref{eq:cubic:relax} and the bound on the second derivatives show that they are smooth functions of $y$, $\lambda$, and $\eps$, also at $\eps = 0$.
This is the case near the periodic orbit.
In these coordinates, the dynamics are
\[
    \dot y = f(y, \lambda, \eps) , \qquad
    \eps \dot \lambda_i = a_i \Psi'(\rho_i) (A_i \beta_i - c_i - \rho_i) ,
\]
where $f$ describes the components of the velocities $a_i (\beta_i - x_i)$ along the solutions of the equations and $\Psi'(\rho_i)$ multiplies each entry by the derivative of $\Psi$.

At $\eps = 0$, we have $\rho_i = 0$, and the right-hand side of the second equation is zero if and only if $A_i \beta_i = c_i$.
Together with \eqref{eq:cubic:relax}, these are the first-order conditions for a best response of user $i$ under the constraint $A_i x_i = c_i$, where $\lambda_i$ is the vector of multipliers.
Since $A_i$ has full row rank, they determine $\beta_i$ and $\lambda_i$, so near the periodic orbit, we get a smooth function $\lambda = h(y)$.
For $\lambda = h(y)$ and $\eps = 0$, the first equation gives the dynamics of the game with the constraints \eqref{eq:cubic:box} and the costs \eqref{eq:cubic:cost}, which have a hyperbolic attracting periodic orbit.
The derivative of the right-hand side of the second equation with respect to $\lambda$ is block-diagonal with the blocks
\[
    -2 B^2 a_i A_i (\nabla_{ii}^2 C_i)^{-1} A_i^\top ,
\]
which are negative definite.
Hence by \cref{lem:slowfast}, the dynamics on the synchronized profiles have a hyperbolic attracting periodic orbit if $M$ is sufficiently large.
Since it is close to the original orbit, all actions and best responses along it are in the interior of the boxes.

There is also an equilibrium close to the original one.
To see this, let $\Phi(x)$ be the vector of the derivatives $\nabla_i C_i(x)$ for all users, and let $A$, $c$, and $\lambda$ consist of all $A_i$, $c_i$, and $\lambda_i$.
We use \eqref{eq:cubic:relax} with $\beta_i = x_i$, and we write $O(\eps)$ for its error term, which is $\eps$ times a smooth function of $x$ and $\eps$.
A synchronized profile $x$ is an equilibrium if
\begin{equation}\label{eq:cubic:static}
    \Phi(x) + A^\top \lambda + O(\eps) = 0 , \qquad
    A x - c = \Psi^{-1}(\eps \lambda) .
\end{equation}
At $\eps = 0$, these are the equilibrium conditions of the original game, and the derivative of the left-hand sides minus the right-hand sides with respect to $(x, \lambda)$ is
\[
    \begin{pmatrix} \nabla \Phi & A^\top \\ A & 0 \end{pmatrix} .
\]
This matrix is nonsingular, since the symmetric part of $\nabla \Phi$ is positive definite and $A$ has full row rank.
By the implicit function theorem, there is a solution close to the original equilibrium for small $\eps$.

If $q = 0$, we first eliminate the fast users.
Their equilibrium for given actions of the slow users satisfies \eqref{eq:cubic:static}, restricted to the variables and equations of the fast users.
By the same argument, the solution is a smooth function of the slow users' actions and of $\eps$.
We insert it for the fast users' actions in the equations above for the slow users.
Then \cref{lem:slowfast} shows that the reduced dynamics on the synchronized profiles also have a hyperbolic attracting periodic orbit if $M$ is sufficiently large.

\subsubsection{A Network without Additional Paths}\label{app:cubic:paths}

It remains to construct an acyclic network in which each user has only her plus path and her minus path.
We also have to show that the periodic orbit attracts all nearby profiles, including those that are not synchronized.

For both purposes, we use many copies of each user and of each edge.
An additional path from a user's source to her destination would have to switch between the paths of different users at shared edges, until it returns to a path of the first user.
We connect the copies such that a short sequence of switches never returns to the first user.
We also ensure that each user shares edges with many different copies of every other user.
Then deviations from a synchronized profile average out, so they hardly affect the best responses.

\paragraph{Averaging over permutations.}
We first replace each shared edge by all edges that we obtain by permuting the $K$ copies for each variable, independently for different variables, and we divide its weight equally among them.
This does not change the costs at synchronized profiles.
Let $\mathcal U$ be the set of users and $\mathcal E$ the set of shared edges after this step, and let $\omega_e$ be the weight of the edge $e \in \mathcal E$.

\paragraph{Copies with labels.}
Now we replace every user $u \in \mathcal U$ by $l$ users $(u, j)$ with the labels $j = 1, \ldots, l$, and every edge $e \in \mathcal E$ by $r l$ edges $(e, b, j)$ with $b = 1, \ldots, r$ and $j = 1, \ldots, l$, each with the weight $\omega_e / r$.
If the user $u$ uses the edge $e$ on one of her two paths, then for every $b$, the user $(u, j)$ uses the edge $(e, b, \pi_{ueb}(j))$ on the corresponding path, where $\pi_{ueb}$ is a permutation of the labels.
Thus if the users $(u, 1), \ldots, (u, l)$ choose the same action for every $u$, their costs are the same as before.
The following lemma shows that we can choose the permutations such that no short sequence of switches returns to the first user and deviations from a synchronized profile average out.

\begin{lemma}\label[lemma]{lem:cubic:lifts}
Let $\mathcal G$ be a finite bipartite graph with the vertex classes $\mathcal U$ and $\mathcal E$, and let $\lambda > 0$.
Then there are positive integers $r$ and $l$ and a permutation $\pi_{ueb}$ of $\{1, \ldots, l\}$ for every edge $ue$ of $\mathcal G$ and every $b \in \{1, \ldots, r\}$ with the following properties.
\begin{enumerate}[label=(\roman*)]
    \item Consider the graph with the vertices $(u, j)$ and $(e, b, j)$ for $u \in \mathcal U$, $e \in \mathcal E$, $b \in \{1, \ldots, r\}$, and $j \in \{1, \ldots, l\}$, in which $(u, j)$ is adjacent to $(e, b, \pi_{ueb}(j))$ for every edge $ue$ of $\mathcal G$ and every $b$. It has no cycle of length at most $2 r |\mathcal E|$.
    \item Let $u$ and $v$ be different neighbors of the same vertex $e$ in $\mathcal G$, and let $z \in \R^l$ be a vector whose entries sum to zero. Then the vector with the entries $\frac1r \sum_{b = 1}^r z_{\pi_{veb}^{-1}(\pi_{ueb}(j))}$ has a norm of at most $\lambda \|z\|$.
\end{enumerate}
\end{lemma}

We prove the lemma after the construction by choosing the permutations at random.
If $r$ is large and $l$ tends to infinity, the probability of~(i) stays bounded away from zero and that of~(ii) tends to one, so both properties can hold at the same time.
For~(ii), much more precise results are known for random regular graphs~\cite{friedman1989second}.

\paragraph{The network.}
We apply \cref{lem:cubic:lifts} to the graph $\mathcal G$ in which each user $u$ is adjacent to the edges in $\mathcal E$ that she uses, with a small number $\lambda > 0$ that we choose below.
We order the $r |\mathcal E|$ pairs $(e, b)$ in an arbitrary way.
Every user $(u, j)$ has her own source and her own destination, and each shared edge has its own two endpoints.
A path of the user $(u, j)$ traverses its shared edges $(e, b, \pi_{ueb}(j))$ in the order of the pairs $(e, b)$.
We connect the source, the consecutive shared edges, and the destination by private connections, each of which consists of two edges with a new vertex between them.
A path without shared edges consists of one private connection.
We give the private edges on each path positive rational weights with the sum $\eta$.
The resulting network is acyclic.
The two paths of a user have no internal vertex in common, since no shared edge is on both of them.

We claim that there is no other path from the source of a user to her destination.
Suppose that there is one.
It starts on a path of this user, and it can switch to another path only at a shared edge.
Since no shared edge is on both paths of the same user, every switch leads to a different user.
At the end, it must be on a path of the first user again, since no other path leads to her destination.
Along the path, the pairs $(e, b)$ increase, so all of these shared edges are different.
Hence the users whose paths it follows and the shared edges at which it switches form a closed walk in the graph of~(i).
This walk has a length of at most $2 r |\mathcal E|$, and it never immediately goes back to the previous vertex.
Therefore it contains a cycle of at most this length, which contradicts~(i).

\paragraph{Attraction of all nearby profiles.}
We call a profile of this network synchronized if all users who represent the same variable choose the same action, i.e., if the action of $(u, j)$ depends neither on $j$ nor on which of the $K$ copies $u$ is.
By \cref{app:cubic:split}, the dynamics on the synchronized profiles have a hyperbolic attracting periodic orbit, and we now consider changes that are orthogonal to the space of these profiles.
We show that they have little effect on the best responses if we choose first $K$ large and then $\lambda$ small.

At a synchronized profile, let $\mathcal J^\times$ be the matrix of the derivatives of the users' marginal costs at their best responses with respect to the other users' current actions.
If $\nu$ users share an edge with weight $\omega$, then its total load is at most $\nu U$, so it contributes at most $3 \omega (\nu U)^2$ to the absolute value of each entry.
The number of users on each shared edge and the total weight of the edges that a user uses are bounded independently of $K$, $r$, and $l$.
For $u, v \in \mathcal U$ with $u \ne v$, let $\mathcal B_{uv}$ be the sum of these bounds over all edges in $\mathcal E$ that both $u$ and $v$ use.
Then the matrix $\mathcal B$ is symmetric, and its row sums are at most a constant $C$ that does not depend on $K$, $r$, and $l$.

The space of all changes that are orthogonal to the synchronized profiles is the sum of two subspaces that are orthogonal to each other and invariant under $\mathcal J^\times$.
\begin{itemize}
    \item The first subspace contains the changes that do not depend on the label $j$ and sum to zero over the $K$ copies for each variable. Because we averaged over permutations, a copy for one variable is affected equally by all copies for another variable, so these effects cancel. Similarly, she is affected equally by the $K - 1$ other copies for the same variable, by at most $C / (K - 1)$ each. Hence the norm of $\mathcal J^\times$ on this subspace is at most $C / (K - 1)$.
    \item The second subspace contains the changes that sum to zero over the labels for each $u \in \mathcal U$. By~(ii), the block of $\mathcal J^\times$ for two users $u$ and $v$ has a norm of at most $\lambda \mathcal B_{uv}$ on such changes. Hence the norm of $\mathcal J^\times$ on this subspace is at most $\lambda C$.
\end{itemize}
The derivative of the best responses is $-D^{-1} \mathcal J^\times$, where $D$ is the diagonal matrix of the second derivatives of the users' costs in their own actions.
These are at least $2 \eta U^2$, and they are equal for all users who represent the same variable.
Hence if first $K$ is sufficiently large and then $\lambda$ is sufficiently small, the norm of the derivative of the best responses is at most $1 / 2$ on the space of all changes that are orthogonal to the synchronized profiles.

First let $q > 0$, and let $v$ be such a change.
By the linearized dynamics,
\[
    \ddt \sum_i \frac{v_i^2}{a_i}
    = 2 \sum_i v_i (w_i - v_i) \le -\|v\|^2 ,
\]
where $w$ is the resulting change in the best responses, so $\|w\| \le \|v\| / 2$.
Hence $v$ decays exponentially.
Together with the result for synchronized profiles, this shows that the network has a hyperbolic attracting periodic orbit.

Now let $q = 0$.
Consider a change $v_s$ in the slow users' actions that is orthogonal to the synchronized profiles.
Let $v_f$ be the resulting change in the equilibrium of the fast users, and let $w_s$ be the change in the best responses of the slow users.
Then $v_f$ is also orthogonal to the synchronized profiles, since the linear equation that determines $v_f$ is compatible with the decomposition of the space and has a unique solution.
Since the best responses of the fast users change by $v_f$, we have
\[
    \|w_s\|^2 + \|v_f\|^2 \le \frac{\|v_s\|^2 + \|v_f\|^2}{4}
\]
and thus $\|w_s\| \le \|v_s\| / 2$.
As above, $v_s$ decays exponentially, so the reduced dynamics have a hyperbolic attracting periodic orbit.

For all $q$, the network also has an equilibrium in the interior, namely the synchronized equilibrium from \cref{app:cubic:split}.
By the facts at the beginning of the proof, it is the unique equilibrium, and it is locally exponentially attracting for all positive speeds.

\begin{proof}[Proof of \cref{lem:cubic:lifts}]
We choose all permutations independently and uniformly at random.
We show that for every sufficiently large $r$, the probability of~(i) has a positive limit as $l$ tends to infinity, and the probability of~(ii) tends to one.

\paragraph{Cycles.}
Let $r$ be given, and let $Z$ be the number of cycles of length at most $2 r |\mathcal E|$ in the graph of~(i).
Consider a graph with $n_1$ vertices and $n_2$ edges, and suppose that for each of its vertices, we prescribe $u$ or $(e, b)$ but not the label.
There are $l^{n_1} (1 + O(1 / l))$ possible choices of the labels, since only vertices with the same $u$ or the same $(e, b)$ need to have different labels.
For each of them, the resulting graph is a subgraph of the random graph with probability $l^{-n_2} (1 + O(1 / l))$ or zero, since its edges prescribe a bounded number of values of the permutations.
Hence the expected number of such subgraphs is of order $l^{n_1 - n_2}$ or zero.

For a cycle, we have $n_1 = n_2$, so $\E[Z]$ converges to some number $\chi \ge 0$.
For every $k$, consider the ordered $k$-tuples of different cycles of length at most $2 r |\mathcal E|$.
By the same calculation, the expected number of $k$-tuples of disjoint cycles converges to $\chi^k$.
If the cycles are not disjoint, their union has more edges than vertices, so the expected number of all other $k$-tuples is $O(1 / l)$.
Hence for every $k$, the $k$th factorial moment of $Z$ converges to $\chi^k$.
It follows that $Z$ converges in distribution to a Poisson random variable with mean $\chi$, and the probability that $Z = 0$ converges to $e^{-\chi} > 0$.

\paragraph{Averages.}
Let $u$ and $v$ be different neighbors of $e$.
The permutations $\pi_{veb}^{-1} \circ \pi_{ueb}$ for $b = 1, \ldots, r$ are independent and uniformly distributed.
Hence the linear map in~(ii) is given by the average $\bar P$ of $r$ independent uniformly distributed permutation matrices.
Let $\Delta = \bar P - \one \one^\top / l$.
Since $\Delta z = \bar P z$ if the entries of $z$ sum to zero, it suffices to show that $\|\Delta\| \le \lambda$ with a probability that tends to one.

For a set $S$ of labels, let $\one_S$ be its indicator vector.
We first show that for every sufficiently small $\delta > 0$ and every sufficiently large $r$, the following is true with a probability that tends to one as $l$ tends to infinity.
\begin{equation}\label{eq:cubic:sets}
    |\one_S^\top \Delta \one_{S'}| \le \delta \sqrt{|S| \, |S'|}
    \qquad \text{for all sets } S, S' \text{ of labels}
\end{equation}
Let $s = |S|$ and $s' = |S'|$.
By symmetry, we can assume that $s \le s'$.
Since the rows of $\bar P$ sum to one, both $\one_S^\top \bar P \one_{S'}$ and $s s' / l$ are at most $s$.
Hence \eqref{eq:cubic:sets} holds if $s \le \delta^2 s'$.
Now let $s > \delta^2 s'$, and let $c_0 = \delta^2 / e^3$.
\begin{itemize}
    \item Suppose that $s' \ge c_0 l$. We reveal the images of the elements of $S$ under the $r$ permutations one after the other. The number of images in $S'$ is $r \one_S^\top \bar P \one_{S'}$, its expected value is $r s s' / l$, and each of the $r s$ steps changes its conditional expectation by at most one. By the Azuma--Hoeffding inequality, \eqref{eq:cubic:sets} is violated with probability at most $2 \exp(-\delta^2 r s' / 2)$. There are at most $4^l$ pairs of sets, so if $r$ is large, the probability that it is violated for any of these pairs tends to zero.
    \item Suppose that $s' < c_0 l$. Then $s s' / l \le \delta \sqrt{s s'}$, so if \eqref{eq:cubic:sets} is violated, more than $\delta r \sqrt{s s'} \ge \delta r s$ of the $r s$ images are in $S'$. Let $k = \lceil \delta r s \rceil$. There are at most $(e / \delta)^k$ sets of $k$ images, and for each of them, the probability that all of these images are in $S'$ is at most $(s' / l)^k$. By the choice of $c_0$ and since $s > \delta^2 s'$, \eqref{eq:cubic:sets} is therefore violated with probability at most
    \[
        \left(\frac{e s'}{\delta l}\right)^k
        \le \left(\frac{e l}{s'}\right)^{-k / 2}
        \le \left(\frac{e l}{s'}\right)^{-\delta^3 r s' / 2} .
    \]
    There are at most $(e l / s')^{2 s'}$ pairs of sets with the sizes $s$ and $s'$. If $\delta^3 r \ge 10$, the probability that \eqref{eq:cubic:sets} is violated for any of these pairs is therefore at most $\sum_{s' < c_0 l} s' (e l / s')^{-3 s'}$. As $l$ tends to infinity, this sum tends to zero, since every term tends to zero and is at most $s' e^{-3 s'}$.
\end{itemize}

It remains to bound the norm of $\Delta$ with \eqref{eq:cubic:sets}.
Let $x$ and $y$ be unit vectors with nonnegative entries.
For $j, k \ge 0$, let $S_j$ be the set of all indices $i$ with $2^{-j - 1} < x_i \le 2^{-j}$ and $S_k'$ the set of all $i$ with $2^{-k - 1} < y_i \le 2^{-k}$.
Let $\alpha_j = 2^{-j} |S_j|^{1/2}$ and $\beta_k = 2^{-k} |S_k'|^{1/2}$.
Then $\sum_j \alpha_j^2 \le 4$ and $\sum_k \beta_k^2 \le 4$.
We divide the sum $x^\top \Delta y$ into parts that belong to the pairs $(S_j, S_k')$, and let $h \ge 1$ be an integer.
\begin{itemize}
    \item On $S_j$, the vector $x$ is the integral of the indicator vectors of the sets $\{i \in S_j : x_i > \xi\}$ over $\xi \in [0, 2^{-j}]$, and similarly for $y$. Hence by \eqref{eq:cubic:sets}, the part for $S_j$ and $S_k'$ is at most $\delta \alpha_j \beta_k$ in absolute value. By the Cauchy--Schwarz inequality, all parts with $|j - k| \le h$ together are at most $4 (2 h + 1) \delta$.
    \item If $j > k + h$, then $x_i y_{i'} \le 2^{-h} y_{i'}^2$ for all $i \in S_j$ and $i' \in S_k'$. Since the absolute values in each column of $\Delta$ sum to at most two, all parts with $j > k + h$ together are at most $2 \cdot 2^{-h}$. The same is true for the parts with $k > j + h$.
\end{itemize}
Thus $|x^\top \Delta y| \le 4 (2 h + 1) \delta + 4 \cdot 2^{-h}$.
For arbitrary unit vectors, we get at most four times this bound by considering their positive and negative parts.
This is less than $\lambda$ if we choose first $h$ large and then $\delta$ small.
Since there are only finitely many choices of $u$, $v$, and $e$, (ii) holds with a probability that tends to one if $r$ is sufficiently large.
\end{proof}

\subsubsection{One Network for All Speed Ratios}\label{app:cubic:one}

\begin{proof}[Proof of \cref{thm:cycle:cubic}]
For every $q \in [0, q_0]$, let $\mathcal N_q$ be the network that we constructed for this $q$ in \cref{app:cubic:paths}.
It can depend on $q$.
We combine finitely many of these networks.

We first consider small $q > 0$ and use the network $\mathcal N_0$, but now with the speed $1 / q$ for the fast users.
Let $y$ and $z$ be the vectors of the slow and the fast users' actions, and let $b_s$ and $b_f$ be the vectors of their best responses.
Then the dynamics are
\[
    p \dot y = b_s(y, z) - y , \qquad
    q \dot z = b_f(y, z) - z .
\]
Near the periodic orbit of the reduced dynamics, all best responses are smooth functions.
The equilibrium $z = h(y)$ of the fast users is the solution of $b_f(y, z) = z$, and by the facts at the beginning of the proof, the derivative of $b_f(y, z) - z$ with respect to $z$ at this point has only eigenvalues with negative real parts.
Hence by \cref{lem:slowfast}, there is some $q_1 \in (0, q_0]$ such that for all $q \in (0, q_1)$, the network $\mathcal N_0$ has a hyperbolic attracting periodic orbit in the interior.

For every $q \in [q_1, q_0]$, the network $\mathcal N_q$ has a hyperbolic attracting periodic orbit if the fast users have the speed $1 / q$.
This orbit persists if we replace the speed $1 / q$ by $1 / q'$ for any $q'$ sufficiently close to $q$.
Since the interval $[q_1, q_0]$ is compact, finitely many networks $\mathcal N_q$ suffice for all speeds with $q \in [q_1, q_0]$.

Consider the disjoint union of $\mathcal N_0$ and these networks.
In each of them, we divide the demands of all users by its number $U$, so that every user sends one unit of traffic.
This multiplies all costs in the network by the same constant $U^{-4}$, so all actions and best responses are divided by $U$.
The first group in the theorem consists of the fast users of all networks and the second group of the slow users of all networks.
Let $R \ge 4000$ be the ratio of the speeds of the two groups, and let $q = p / R \in (0, q_0]$.
By a change of the unit of time, we can assume that the speeds are $1 / q$ and $1 / p$.
Then at least one of the networks has a hyperbolic attracting periodic orbit in the interior.
In each of the other networks, the equilibrium is in the interior and locally exponentially attracting.
Together, they form an attracting periodic orbit of the union, along which all actions and best responses split the traffic of every user strictly between her two paths.
The unique equilibrium of the union consists of the equilibria of all networks, so it is interior and locally exponentially attracting for all positive speeds.

Finally, all edges have positive rational weights.
We multiply all weights by a common denominator, which does not change the best responses, and we replace every edge with an integer weight $\omega$ by a chain of $\omega$ edges.
Then all edges have the delay $S^3 / 3$.
\end{proof}

\section{Rates of Convergence}\label{app:rates}

\Cref{tab:rates,tab:rates:budgets,tab:rates:markets} collect our bounds on the rate of convergence.
For each result, they give a bound on the distance to the limit and a bound on the Nash gap under the assumptions of the cited result.
As explained in \cref{sec:model:dynamics}, we measure the distance between the actions that the players adjust, and we measure the Nash gap in the original utilities of the game.
By \eqref{eq:rates:units}, each bound on the Nash gap also applies to the largest gain of any player in fixed utility units.

In the first part of each table, an entry $\gamma$ stands for the bound $O(e^{-\gamma t})$, where the constant can depend on the game, the speeds, and the trajectory.
In the second part, the entries are bounds on the two quantities themselves.
The distance is measured to the limit of the trajectory, even if this limit is not a Nash equilibrium.
For example, in Cournot competition with $n$ firms and inverse demand $A S^{-\nu}$, all outputs tend to zero if $n \le \nu$, although zero output is not an equilibrium (\cref{thm:cournot}).
The Nash gap then tends to zero if $n = \nu$ and to infinity if $n < \nu$.

After the tables, we give two general tools.
\Cref{app:rates:comparison} relates the distance to the limit and the Nash gap, and \cref{app:rates:linear} derives rates from the linearization of the dynamics at an equilibrium.
The remaining subsections prove the bounds that we did not prove together with the respective theorems, in the order of the main text.

\paragraph{Time to an approximate equilibrium.}
A bound on the Nash gap also bounds the time after which the players are at an $\eps$-Nash equilibrium.
Fix the utility units $\sigma_i$ from \eqref{eq:rates:units}, and let $m_\lambda = \min_i \lambda_i \sigma_i$.
If $G_\lambda(x(t)) \le C e^{-\gamma t}$ for all $t \ge t_0$, where $C, \gamma > 0$, then $x(t)$ is an $\eps$-Nash equilibrium at every time
\[
    t \ge \max\left\{t_0,\ \frac1\gamma \log\left(\frac{C}{m_\lambda \eps}\right)\right\} .
\]
If instead $G_\lambda(x(t)) \le C t^{-\beta}$ for some $\beta > 0$, we replace the second term in the maximum by $(C / (m_\lambda \eps))^{1 / \beta}$.

Some of our results give all constants in this bound.
For example, in a socially concave game in which all speeds equal $a$, \cref{thm:social} gives $t_0 = 0$, $\gamma = a$, and $C = G_\lambda(x(0))$ for the weights $\lambda_i$ from social concavity.
In Lottery Blotto with proportional values $v_{ij} = w_i v_j$ and with equal speeds or two players, \cref{cor:common} gives $t_0 = 0$, $\gamma = \amin$, and $C = (\amax / \amin) G_\lambda(x(0))$ for the weights $\lambda_i = 1 / w_i$.
In general, however, an exponent alone does not bound the time needed to reach a given accuracy uniformly over games or initial profiles, since $C$ and $t_0$ can depend on both.

\paragraph{Dependence on the game.}
Many exponents in the tables depend only on $\amin$, whereas others become arbitrarily small as the game varies.
For example, consider Trading Post with $n$ buyers who have the same fairness parameter $\alpha \in (1, 2]$.
The supremum of the exponents for the distance to the equilibrium that hold in all such markets is of order $\amin \min\{\alpha - 1, 2 - \alpha + 1 / n\}$ (\cref{prop:rates:ces}).
It tends to zero as $\alpha$ tends to one, and for $\alpha = 2$ it also tends to zero as the number of buyers grows.
For $\alpha = 1$, the distance decays exponentially in every market, but no positive exponent holds in all markets, even with two buyers.
If no buyer receives more than three-quarters of any good at the equilibrium, on the other hand, the exponent $\amin / 6$ holds for all $\alpha \in [1, 2]$ and any number of buyers (\cref{prop:rates:ces:shares}).

In Cournot competition with $1 < \nu < n$, the exponents also depend on $n$ and $\nu$ (\cref{prop:rates:cournot}).
If $\nu$ is an integer, both quantities again decay exponentially in every game, but no positive exponent holds for all cost functions.
For $n = \nu$, the total output tends to zero, but no positive power of $1 / t$ bounds it for all cost functions.

\clearpage
\begin{table}[!htbp]
\centering\small
\renewcommand{\arraystretch}{1.12}
\begin{tabularx}{\linewidth}{@{}Y L{.185\linewidth} L{.19\linewidth}@{}}
\toprule
Setting & Distance to the limit & Nash gap \\
\midrule
\multicolumn{3}{@{}l}{\emph{Exponential decay. An entry $\gamma$ stands for the bound $O(e^{-\gamma t})$, and $a = \amin$.}}\\\addlinespace[3pt]
Social concavity and equal speeds (\cref{thm:social}) & --- & $a$\\\addlinespace[3pt]
Social concavity and two players with Lipschitz continuous utilities (\cref{thm:social}) & --- & $a / 2$\\\addlinespace[3pt]
\subrow If the slower player's utility is, in her own action, $C^2$ and uniformly strongly concave or a polynomial of bounded degree (\cref{app:thm:social:proof}) & --- & $a$\\\addlinespace[3pt]
Social concavity and uniform strong concavity in the players' own actions, with equal speeds or with two players and $C^2$ utilities (\cref{thm:social,lem:rates:distance}) & $a / 2$ & $a$\\\addlinespace[3pt]
Social concavity and the curvature bound of \cref{thm:social:robust}, with strict inequality in \eqref{eq:social:ratio} and $\gamma$ from \eqref{eq:rates:robust} & $\gamma \amax / 2$ & $\gamma \amax$\\\addlinespace[3pt]
\subrow With equality in \eqref{eq:social:ratio} (\cref{thm:social:robust}) & exponential & exponential\\\addlinespace[3pt]
Best responses that minimize a common quadratic function as in \cref{prop:potential} & exponential & exponential for Lipschitz continuous utilities\\\addlinespace[3pt]
Strong monotonicity, for initial profiles close to the equilibrium (\cref{thm:rosen}), with $\delta = a \min\{1, \mu / L\}$ & $\delta / 2$ & $\delta$\\\addlinespace[3pt]
\subrow With bilinear interactions, for all initial profiles (\cref{app:thm:rosen:proof}), with $\delta = a \min\{1, 2 \mu / L\}$ & $\delta / 2$ & $\delta$\\\addlinespace[3pt]
Quadratic monotone games on polytopes as in \cref{cor:pa}, if the three profiles in \cref{thm:spectrum}(c) do not exist & exponential & exponential\\
\midrule
\multicolumn{3}{@{}l}{\emph{Other rates. The entries are bounds on the quantities themselves.}}\\\addlinespace[3pt]
Monotone games as in \cref{thm:null} with locally Lipschitz continuous $DF$, for initial profiles close to the equilibrium & $o(1)$ & $o(t^{-2})$\\\addlinespace[3pt]
The three-player example with costs of degree $2 m$ in \cref{app:rates:null} & $\Theta(t^{-1 / (2 m - 2)})$ & $\Theta(t^{-1 / (m - 1)})$\\
\bottomrule
\end{tabularx}
\caption{\small Rates for general classes of games.
A dash means that the trajectory approaches the set of Nash equilibria but need not converge to a single profile.
For strongly monotone games, $\mu$ is the constant of strong monotonicity, and $L$ bounds the norms of the second derivatives of the utilities in the players' own actions, after the weights are absorbed into the utilities.
The last row describes particular trajectories for each integer $m \ge 2$.}\label{tab:rates}
\end{table}

\begin{table}[!htbp]
\centering\small
\renewcommand{\arraystretch}{1.12}
\begin{tabularx}{\linewidth}{@{}Y L{.185\linewidth} L{.19\linewidth}@{}}
\toprule
Setting & Distance to the limit & Nash gap \\
\midrule
\multicolumn{3}{@{}l}{\emph{Exponential decay. An entry $\gamma$ stands for the bound $O(e^{-\gamma t})$, and $a = \amin$.}}\\\addlinespace[3pt]
Lottery Blotto with proportional values and general scores, for equal speeds or two players (\cref{cor:common}) & $a / 2$ & $a$\\\addlinespace[3pt]
\subrow With $f_{ij}(x) = x$ and two players (\cref{app:rates:balanced}) & $a$ & $2 a$\\\addlinespace[3pt]
\subrow With $f_{ij}(x) = x$ and three or more players, for trajectories that converge to the equilibrium (\cref{app:rates:balanced}) & $a / [2 (1 - B_{\min})]$ & $a / (1 - B_{\min})$\\\addlinespace[3pt]
Lottery Blotto with nearly proportional values, for trajectories that converge to the equilibrium (\cref{prop:rates:values}) & $a / 2$ & $a$\\\addlinespace[3pt]
Lottery Blotto under the bounds on the largest budget in \cref{thm:small,thm:future:small} & $a / 2$ & $a$\\\addlinespace[3pt]
Lottery Blotto with two players, equal budgets, and $\Gamma \le 2$ (\cref{prop:rates:disagreement}), with \mbox{$h = (\sqrt\Gamma + 1 / \sqrt\Gamma - 2) / 4$} & $(1 - h) a$ & $2 (1 - h) a$\\\addlinespace[3pt]
Lottery Blotto with two battlefields and no budget above $1 / 3$ (\cref{prop:rates:fields}) & $a / 2$ & $a$\\\addlinespace[3pt]
\subrow If $A + B + A B \le 1$, for initial profiles close to the equilibrium, with $r = (1 - 1 / \sqrt 2) a$ & $r$ & $2 r$\\\addlinespace[3pt]
Trading Post with CES preferences and $1 \le \alpha_i \le 2$ (\cref{thm:ces}) & some $r > 0$ & $2 r$\\\addlinespace[3pt]
\subrow Supremum of the exponents for a common $\alpha \in (1, 2]$ (\cref{prop:rates:ces}) & \multicolumn{2}{l@{}}{$\Theta\big(a \min\{\alpha - 1, 2 - \alpha + 1 / n\}\big)$ for both}\\\addlinespace[3pt]
\subrow Under condition (ii) or (iii) of \cref{thm:ces} (\cref{prop:rates:ces:shares}), with $r = a / \max\{6, \max_i \alpha_i\}$ & $r$ & $2 r$\\\addlinespace[3pt]
Trading Post with perfect complements, if a Nash equilibrium exists (\cref{thm:leontief}) & exponential & exponential\\\addlinespace[3pt]
Charitable giving with common ideal funding (\cref{prop:gifts}) & $a$ & $a$\\\addlinespace[3pt]
Charitable giving with different preferences, for the trajectories in \cref{thm:gifts} & exponential & exponential\\
\midrule
\multicolumn{3}{@{}l}{\emph{Other rates. The entries are bounds on the quantities themselves.}}\\\addlinespace[3pt]
Lottery Blotto with two players and two battlefields, if the limit is a double root of \eqref{eq:fields:cubic} (\cref{prop:rates:fields}) & $O(t^{-1})$ & $O(t^{-4})$\\\addlinespace[3pt]
\subrow If the limit is a triple root & $O(t^{-1/2})$ & $O(t^{-3})$\\\addlinespace[3pt]
Lottery Blotto with two players and three battlefields, near the equilibrium at the Hopf bifurcation in \cref{app:thm:cycle:blotto:proof} & $O(t^{-1/2})$ & $O(t^{-1})$\\\addlinespace[3pt]
Trading Post with perfect complements, if no Nash equilibrium exists (\cref{thm:leontief}) & $O(t^{-1})$ & $O(t^{-1})$\\
\bottomrule
\end{tabularx}
\caption{\small Rates for Lottery Blotto, Trading Post, and charitable giving.
In Lottery Blotto, the total budget is one, $B_{\min}$ is the smallest budget, and $A$ and $B$ are the two largest budgets.
For nearly proportional values, \cref{thm:values} gives convergence for nearly equal speeds and for two players, and it gives local convergence for all speeds.}\label{tab:rates:budgets}
\end{table}

\begin{table}[!htbp]
\centering\small
\renewcommand{\arraystretch}{1.12}
\begin{tabularx}{\linewidth}{@{}Y L{.185\linewidth} L{.19\linewidth}@{}}
\toprule
Setting & Distance to the limit & Nash gap \\
\midrule
\multicolumn{3}{@{}l}{\emph{Exponential decay. An entry $\gamma$ stands for the bound $O(e^{-\gamma t})$, and $a = \amin$.}}\\\addlinespace[3pt]
Contests and the Kelly mechanism with equal speeds and $\kappa < 1$ in \cref{thm:units} & $(1 - \kappa) a / 2$ & $(1 - \kappa) a$\\\addlinespace[3pt]
\subrow For $V_i(p) = v_i p^{\nu_i}$ with $0 < \nu_i \le 1$ & $a / 2$ & $a$\\\addlinespace[3pt]
Contests and the Kelly mechanism, for trajectories that converge to an equilibrium (\cref{prop:kellyrate}), with $r = 2 a / (2 + H)$ if $n = 2$ and $r = \min\{a / 2, 2 a / (2 + H)\}$ if $n \ge 3$ & $r$ & $2 r$\\\addlinespace[3pt]
Cournot competition with $0 < \nu < n$ and $r = \gamma a$, where $\gamma > 0$ is from \cref{prop:rates:cournot} & $r$ & $2 r$ if all firms produce at the equilibrium, $\min\{2 r, a\}$ in general\\\addlinespace[3pt]
\subrow For $0 < \nu \le 1$, $r = 2 a / (3 - \nu)$ if $n = 2$ and $r = a / 2$ if $n \ge 3$ & $r$ & as in the previous row\\\addlinespace[3pt]
\subrow For an integer $\nu$ with $2 \le \nu < n$ & exponential & exponential\\\addlinespace[3pt]
Cournot competition in several markets and routing on parallel links with delays $(c_e (S_e + B_e))^d$ (\cref{thm:future:markets,thm:future:power,app:rates:markets}) & $8 a / [9 (d + 1)]$ & $16 a / [9 (d + 1)]$\\\addlinespace[3pt]
Congestion games with delays of degree at most two, or at most three if $\amax \le 4 a$ (\cref{thm:future:loads}) & exponential & exponential\\\addlinespace[3pt]
Congestion games with user-specific affine delays and $R < R_n$ (\cref{app:rates:affine}), with $\lambda$ from \eqref{eq:affine:factor} & $\lambda a$ & $2 \lambda a$\\\addlinespace[3pt]
Parallel links in the three cases of \cref{thm:route}, with $r = a / (2 + E)$ for finite $E$ and some $r > 0$ otherwise & $r$ & $2 r$\\\addlinespace[3pt]
Parallel links under condition (i) of \cref{thm:route:many} & some $r > 0$ & $2 r$\\\addlinespace[3pt]
\subrow Under condition (ii) & $a / 500$ & $a / 250$\\\addlinespace[3pt]
Parallel links with delays $c_e + d_e S^r$ for $1 \le r \le 9$ and equal demands (\cref{thm:quartic}(i), \cref{app:rates:links}), with \mbox{$\mu = a / [2 + (r - 1) / n]$} & $\mu$ & $2 \mu$\\\addlinespace[3pt]
\subrow For $r = 4$ and different demands, for initial profiles close to the equilibrium and for all of them if $\amax \le 5 a / 2$ & $7 a / 80$ & $7 a / 40$\\
\midrule
\multicolumn{3}{@{}l}{\emph{Other rates. The entries are bounds on the quantities themselves.}}\\\addlinespace[3pt]
Cournot competition with $n = \nu$ (\cref{app:thm:cournot:proof}) & $o(1)$ & $O(t^{-1 - 1 / n})$\\\addlinespace[3pt]
Cournot competition with $n < \nu$, with $\lambda$ from \eqref{eq:cournot:shares} & $\Theta(e^{-\lambda t})$ & $\Theta(e^{(\nu - 1) \lambda t})$\\
\bottomrule
\end{tabularx}
\caption{\small Rates for contests, Cournot competition, and congestion games.
For Cournot competition in one market, the price is $A S^{-\nu}$ as in \cref{thm:cournot}.
\Cref{prop:kellyrate,prop:rates:cournot} state additional assumptions near the equilibrium.
The number $H$ bounds the curvature of the value functions as in \cref{prop:kellyrate}, and $E$ bounds $S \ell_{ie}''(S) / \ell_{ie}'(S)$ at all feasible positive loads.}\label{tab:rates:markets}
\end{table}

\clearpage
\subsection{Comparing the Distance to the Limit and the Nash Gap}\label{app:rates:comparison}

We first bound the distance to the limit in terms of the Nash gap.
If the utilities are strongly concave in the players' own actions, the Nash gap bounds the current velocity.
Integrating the velocity then bounds the remaining length of the trajectory.

\begin{lemma}\label[lemma]{lem:rates:distance}
Suppose that for some $\mu > 0$, each player's utility is $\mu$-strongly concave in her own action.
If $G_\lambda(x(t)) \le C e^{-\gamma t}$ for all $t \ge t_0$, where $\gamma > 0$, then the trajectory has a limit $x^\infty$, and for all $t \ge t_0$,
\[
    \|x(t) - x^\infty\|_2 \le \frac2\gamma
    \sqrt{\frac{2 C}{\mu} \max_i \frac{a_i^2}{\lambda_i}} \; e^{-\gamma t / 2} .
\]
\end{lemma}
\begin{proof}
Since $b_i$ maximizes a $\mu$-strongly concave function over $X_i$, we have $g_i(x) \ge \mu \|b_i - x_i\|_2^2 / 2$, even if $b_i$ lies on the boundary of $X_i$.
Hence at almost every time,
\[
    \|\dot x\|_2^2 = \sum_i a_i^2 \|b_i - x_i\|_2^2
    \le \frac2\mu \max_i \frac{a_i^2}{\lambda_i} \, G_\lambda(x) .
\]
Integrating the resulting bound on $\|\dot x\|_2$ from $t$ to infinity proves the claim.
\end{proof}

Conversely, the Nash gap is often at most a constant times the squared distance to the limit.
This can fail if the limit is an equilibrium on the boundary.
There, if a player moves a small distance in a feasible direction, her utility can decrease by an amount proportional to this distance.
The next lemma shows that this linear part of her gain eventually decays at her own speed.

\begin{lemma}\label[lemma]{lem:rates:gains}
Suppose that the action sets are polytopes, and consider a trajectory that converges to a Nash equilibrium $x^*$.
Suppose that for all profiles $x$ near $x^*$, the best responses are unique, the utilities are continuously differentiable in the players' own actions, and
\[
    \|b_i(x_{-i}) - x_i^*\|_2 + \|\nabla_i u_i(x) - \nabla_i u_i(x^*)\|_2 = O(\|x - x^*\|_2)
    \qquad\text{for every } i .
\]
Let $L_i(y_i) = \langle \nabla_i u_i(x^*), x_i^* - y_i \rangle$, which is nonnegative on $X_i$.
Then for all positive weights $\lambda_i$, there are constants $C$ and $T$ such that for all $t \ge T$,
\begin{equation}\label{eq:rates:face}
    G_\lambda(x(t)) \le C \|x(t) - x^*\|_2^2
    + \sum_i \lambda_i L_i(x_i(T)) e^{-a_i (t - T)} .
\end{equation}
If $x^*$ lies in the relative interior of $X$, the sum vanishes, and the action sets can be arbitrary convex sets instead of polytopes.
Suppose that in this case, the utilities are also uniformly strongly concave in the players' own actions near $x^*$, and that the derivative of $b(x) - x$ at $x^*$ is invertible on the subspace parallel to the affine hull of $X$.
Then for all profiles near $x^*$, the Nash gap is at least a positive constant times $\|x - x^*\|_2^2$ and at most a constant times $\|x - x^*\|_2^2$.
\end{lemma}

In particular, if the distance to $x^*$ decays with exponent $\gamma$, then the Nash gap decays with exponent $\min\{2 \gamma, \amin\}$, and with exponent $2 \gamma$ if $x^*$ lies in the relative interior of $X$.

\begin{proof}
The optimality of $x_i^*$ gives $L_i \ge 0$ on $X_i$.
We first show that $L_i(b_i) = 0$ for all profiles sufficiently close to $x^*$.
Consider a vertex $v$ of $X_i$ with $L_i(v) > 0$.
As $x$ tends to $x^*$, the inner product $\langle \nabla_i u_i(b_i, x_{-i}), v - b_i \rangle$ tends to $-L_i(v)$, so it is negative near $x^*$.
Now write $b_i$ as a convex combination of vertices $v$ of $X_i$.
By the optimality of $b_i$, all inner products $\langle \nabla_i u_i(b_i, x_{-i}), v - b_i \rangle$ are nonpositive, and their average with the weights of the convex combination is zero.
Hence they vanish for every vertex with positive weight, so all these vertices satisfy $L_i(v) = 0$.
Since $L_i$ is affine, it follows that $L_i(b_i) = 0$.
By \eqref{eq:br}, we therefore have $L_i(x_i(t)) = L_i(x_i(T)) e^{-a_i (t - T)}$ for all $t \ge T$ if $T$ is sufficiently large.

Consider next the segment from $x_i$ to $b_i$, while the other players' actions remain $x_{-i}$.
Its length is $O(\|x - x^*\|_2)$, and on it, the gradient of $u_i$ in the player's own action differs from $\nabla_i u_i(x^*)$ by $O(\|x - x^*\|_2)$.
Integrating the gradient along the segment gives
\[
    g_i(x) = L_i(x_i) - L_i(b_i) + O(\|x - x^*\|_2^2) .
\]
This proves \eqref{eq:rates:face}.

If $x^*$ lies in the relative interior of $X$, the gradient $\nabla_i u_i(x^*)$ is orthogonal to all feasible directions, so $L_i = 0$ on $X_i$.
Hence we do not need the argument with the vertices of $X_i$, and \eqref{eq:rates:face} holds for all convex action sets.
Under the additional assumptions, the Nash gap is at least a positive constant times $\|b(x) - x\|_2^2$ by strong concavity, and $\|b(x) - x\|_2$ is at least a positive constant times $\|x - x^*\|_2$ near $x^*$.
\end{proof}

We can also complete the rates for \cref{prop:potential}, in which the best responses minimize a common quadratic function.
There, the distance to the limit decays exponentially even if the utilities are only continuous.
By \cref{app:prop:potential:proof}, the best responses are Lipschitz continuous, so $b(x(t))$ converges to the same equilibrium exponentially.
If the utilities are Lipschitz continuous near this equilibrium, the Nash gap therefore decays exponentially as well.
In a weighted potential game with a quadratic potential, this assumption is not needed, since each gain is a constant multiple of the corresponding change in the potential.

\subsection{Rates from the Linearization}\label{app:rates:linear}

Several sharp exponents in this appendix come from the linearization of the dynamics at an equilibrium.
We first show that the linearization determines the exponent of the nonlinear dynamics.
We then bound the exponent of the linearization if each player's best response depends on the sum of the other players' actions, as in contests, Cournot competition, and Lottery Blotto with two battlefields.

\begin{lemma}\label[lemma]{lem:rates:linear}
Let $\dot z = A z + N(z)$ near the origin in $\R^k$, where $N$ is continuous and $\|N(z)\| \le C \|z\|^2$.
Let $-\lambda$ be the largest real part of an eigenvalue of $A$, and suppose that $\lambda > 0$.
\begin{enumerate}[label=(\roman*)]
\item Suppose that $\|e^{A t}\| = O(e^{-r t})$, where $0 < r \le \lambda$.
Then $\|z(t)\| = O(e^{-r t})$ for every solution that converges to the origin.
This remains true if the equation contains an additional term of order $O(e^{-r' t})$ with $r' > r$.
\item For every $r > \lambda$, there are solutions that start arbitrarily close to the origin and converge to it, but do not satisfy $\|z(t)\| = O(e^{-r t})$.
\end{enumerate}
\end{lemma}

The assumption in (i) holds for every $r < \lambda$, and for $r = \lambda$ if all eigenvalues with real part $-\lambda$ are semisimple, for example if they are simple.
We apply the lemma to the displacement from an equilibrium in local coordinates, in which we have eliminated linear constraints such as budget constraints.
For part (ii), the equilibrium has to lie in the relative interior of $X$, so that every small displacement is feasible.
If it lies on the boundary, we can still use part (ii) within an invariant face of $X$ that contains the equilibrium in its relative interior.

\begin{proof}
For (i), let $\|e^{A t}\| \le M e^{-r t}$ for all $t \ge 0$.
Solving the equation with $N(z(s))$ as an inhomogeneous term gives
\[
    e^{r t} \|z(t)\| \le M \|z(0)\|
    + M C \int_0^t e^{-r s} \big(e^{r s} \|z(s)\|\big)^2 \dd s .
\]
Hence the function $Y(t) = \max_{0 \le s \le t} e^{r s} \|z(s)\|$ satisfies
\[
    Y(t) \le M \|z(0)\| + \frac{M C}{r} Y(t)^2 .
\]
If $\|z(0)\| > 0$ is sufficiently small, this inequality fails for $Y(t) = 2 M \|z(0)\|$.
Since $Y$ is continuous and $Y(0) < 2 M \|z(0)\|$, it never reaches this value.
Thus $\|z(t)\| \le 2 M \|z(0)\| e^{-r t}$ for all $t \ge 0$.
Every solution that converges to the origin satisfies the condition on the initial value from some time on.

An additional term of order $O(e^{-r' t})$ in the equation changes only the first term of the bound.
If we start at time $T$ instead of zero, it adds at most a constant times $e^{-r' T} / (r' - r)$ to $M \|z(T)\|$.
For large $T$, this sum is as small as we need for the argument above.

For (ii), take a complex left eigenvector $w$ of $A$, i.e., $w^\top A = \mu w^\top$, with $\Re \mu = -\lambda$.
Then
\[
    e^{-\mu t} w^\top z(t)
    = w^\top z(0) + \int_0^t e^{-\mu s} w^\top N(z(s)) \dd s .
\]
By the bound just proved with $r = 3 \lambda / 4$, the integrand is at most a constant times $\|z(0)\|^2 e^{-\lambda s / 2}$.
Hence the integral converges absolutely, and it is $O(\|z(0)\|^2)$ uniformly in $t$.
Choose a real vector $v$ with $w^\top v \ne 0$ and start at $z(0) = \epsilon v$.
For sufficiently small $\epsilon > 0$, the right side then has a nonzero limit as $t \to \infty$.
Thus $\|z(t)\|$ is at least a positive constant times $e^{-\lambda t}$ for large $t$.
\end{proof}

If the Nash gap is comparable to the squared distance to the equilibrium, as in the last part of \cref{lem:rates:gains}, then \cref{lem:rates:linear}(ii) also shows that no exponent larger than $2 \lambda$ holds for the Nash gap.

\paragraph{Slopes of the best responses.}
Suppose that the actions are scalar and that near an equilibrium, each player's best response is a differentiable function of the sum of the other players' actions.
Let $k_i$ be the slope of this function at the equilibrium.
Then the linearization is
\begin{equation}\label{eq:rates:slopes}
    \dot z_i = a_i \Big[k_i \sum_j z_j - (1 + k_i) z_i\Big] .
\end{equation}
If $k_i$ is positive, player $i$ raises her action when the others raise their total, and if $k_i$ is negative, she lowers it.
We now show that we can bound the exponent separately for these two groups of players.

Suppose first that $z_i = 0$ for all players with $k_i = 0$.
Let $\sum_+$ and $\sum_-$ denote the sums over the players with positive and with negative slopes, and let
\[
    W = \sum_{k_i \ne 0} \frac{z_i^2}{2 a_i |k_i|} .
\]
With these weights, the speeds and the magnitudes of the slopes cancel in the terms of $\dot W$ that contain the total $\sum_j z_j$, and only the signs of the slopes remain.
In $-\dot W$, these terms add up to
\[
    -\Big(\sum\nolimits_+ z_i - \sum\nolimits_- z_i\Big)
    \Big(\sum\nolimits_+ z_i + \sum\nolimits_- z_i\Big)
    = \Big(\sum\nolimits_- z_i\Big)^2 - \Big(\sum\nolimits_+ z_i\Big)^2 ,
\]
so the products between the two groups cancel.
Hence $-\dot W = Q_+ + Q_-$, where
\begin{equation}\label{eq:rates:forms}
    Q_+ = \sum\nolimits_+ \frac{1 + k_i}{k_i} z_i^2 - \Big(\sum\nolimits_+ z_i\Big)^2 ,
    \qquad
    Q_- = \sum\nolimits_- \frac{1 + k_i}{|k_i|} z_i^2 + \Big(\sum\nolimits_- z_i\Big)^2 .
\end{equation}

Let $0 < \gamma \le 1$.
If each of these forms is at least $\gamma \sum z_i^2 / |k_i|$, where the sum is over its own group, then $-\dot W \ge 2 \amin \gamma W$, so the linearization has the exponent $\amin \gamma$.
If a group consists of a single player, its form equals $z_i^2 / |k_i|$, so the bound holds for $\gamma = 1$.
For the players with positive slopes, the bound is equivalent to
\begin{equation}\label{eq:rates:positive}
    \sum\nolimits_+ \frac{k_i}{1 + k_i - \gamma} \le 1
\end{equation}
by the Cauchy--Schwarz inequality.
For the players with negative slopes, it suffices that $1 + k_i \ge \gamma$ for each of them.
Sometimes the square in $Q_-$ allows a larger $\gamma$.

It remains to include the players with $k_i = 0$.
The displacement of such a player decays with exponent $a_i$, independently of the others, and it enters the equations of the other players as an additional term.
If $\gamma < 1$, this term does not change their exponent, since
\[
    \int_0^t e^{-\amin \gamma (t - s)} e^{-a_i s} \dd s
    \le \frac{e^{-\amin \gamma t}}{a_i - \amin \gamma} .
\]
Whenever we use $\gamma = 1$ below, either all slopes are zero or none of them is.

\paragraph{Sharp exponents for Lottery Blotto.}
We use \cref{lem:rates:linear} to show that the exponents in \cref{cor:common,thm:small,thm:future:small} cannot be increased.
Suppose that all $n$ players have the budget $1 / n$ and the same values $v_j$ with $\sum_j v_j = 1$, and that all speeds equal $a$.
At the equilibrium, every player spends $v_j / n$ on battlefield $j$, and $c_i = \sqrt{n / (n - 1)}$ in \eqref{eq:blotto:response}.
Consider displacements from the equilibrium that add up to zero over the players on every battlefield.
The expenditures of a player's opponents on a battlefield then change by the negative of her own change.
The total expenditure of her opponents does not change, and $s_{ij}$ is proportional to $v_j$ at the equilibrium, so $c_i$ does not change to first order.
Hence on battlefield $j$, the slope of her best response is
\[
    \frac{c_i}{2} \sqrt{\frac{v_j}{s_{ij}}} - 1 = \frac{n}{2 (n - 1)} - 1 = -\frac{n - 2}{2 (n - 1)} .
\]
In the linearization, these displacements therefore decay with exponent
\[
    a \left(1 - \frac{n - 2}{2 (n - 1)}\right) = \frac{a n}{2 (n - 1)} ,
\]
which tends to $a / 2$ as $n$ grows.
For large $n$, the game also satisfies the conditions of \cref{thm:small,thm:future:small}.
By \cref{lem:rates:linear}(ii), no exponent larger than $a / 2$ for the distance therefore holds in all games of any of these results.
Since the equilibrium is in the interior and the linearization is invertible, no exponent larger than $a$ holds for the Nash gap.

\paragraph{Sharp exponents for routing.}
For $E = 0$, the exponents in \cref{thm:route} cannot be increased either.
Consider two users with the same demand on two links with the same affine delay.
Near the equilibrium, a user's best response on the first link has slope $-1/2$ in the load of the other user.
If both speeds equal $a$, the difference between the two users' loads therefore decays exactly with exponent $a / 2$.
If the two loads differ initially, the Nash gap decays exactly with exponent $a$, since the costs are quadratic and the equilibrium is in the interior.
This game is also socially concave with unit weights, since each user's cost is affine in the other user's load and the sum of the costs is convex.
Hence the exponent $a / 2$ for the distance in \cref{sec:gap:social} cannot be increased.

\subsection{Socially Concave Games with Different Speeds}\label{app:rates:robust}

We prove explicit rates for \cref{thm:social:robust} if \eqref{eq:social:ratio} holds with strict inequality.
Let $r_* = \amin / \amax = 1 / R$ and
\begin{equation}\label{eq:rates:robust}
    \gamma = \frac{1 + r_* - (1 - r_*) \sqrt{4 \kappa - 3}}{2} .
\end{equation}
Let $\lambda_i$ be the weights from social concavity and $r_i = a_i / \amax$.
We show that for all $t \ge 0$, the Nash gap with the weights $\lambda_i r_i$ is at most $e^{-\gamma \amax t}$ times its initial value.
By \cref{lem:rates:distance}, the distance to the limit is then $O(e^{-\gamma \amax t / 2})$.

If $r_* = 1$, then all speeds are equal and $\gamma = 1$, and the claim is part of \cref{thm:social}.
Suppose that $r_* < 1$.
Then $\gamma$ is the smaller solution of
\[
    (r_* - \gamma) (1 - \gamma) = (\kappa - 1) (1 - r_*)^2 .
\]
The strict inequality in \eqref{eq:social:ratio} says that the left side exceeds the right side at $\gamma = 0$, so $0 < \gamma \le r_*$.

As in \cref{app:thm:social:robust:proof}, we absorb the weights $\lambda_i$ into the utilities and rescale time such that $\amax = 1$.
It suffices to show that the expression in brackets in \eqref{eq:social:partial} is at most $-\gamma g_i$ for every player.
We fix a player and use the notation of that proof, in particular the function $H$ with $M \le H(s) \le \kappa M$ for $0 \le s \le 1$.
Adding $\gamma g$ to the expression in brackets and writing $g$ and $f'(0)$ in terms of $H$ gives
\[
    -(r - \gamma) f'(1) - \tfrac12 (1 - r) M
    + \int_0^1 \big[1 - r - (1 - \gamma) s\big] H(s) \dd s .
\]
The coefficient of $H(s)$ changes its sign at $s = (1 - r) / (1 - \gamma)$, which lies in $[0, 1]$ since $\gamma \le r_* \le r$.
We bound $H(s)$ from above by $\kappa M$ where the coefficient is positive and from below by $M$ where it is negative.
Hence the expression is at most
\[
    -(r - \gamma) f'(1)
    + \frac M2 \left[\frac{(\kappa - 1) (1 - r)^2}{1 - \gamma} - (r - \gamma)\right] .
\]
The first term is nonpositive.
The second term is zero for $r = r_*$ by the choice of $\gamma$, and it is nonpositive for $r \ge r_*$ since the difference in square brackets decreases with $r$.

\subsection{Exponential Convergence with Piecewise Affine Best Responses}\label{app:rates:pa}

We prove \cref{cor:pa}.
We first show that every trajectory of a piecewise affine vector field approaches its set of zeros exponentially fast, if it approaches this set at all and the zeros are stable.
The result does not require the zeros to be isolated.

\begin{lemma}\label[lemma]{lem:rates:pa}
Let $f$ be a continuous vector field on a polytope $X$ that is affine on each of finitely many polytopes that cover $X$.
Suppose that solutions of $\dot x = f(x)$ that start in $X$ stay in $X$, that every solution approaches the set $\mathcal Z$ of zeros of $f$, and that every zero is Lyapunov stable.
Then there are constants $C, \gamma > 0$ such that for every solution in $X$ and all $t \ge 0$,
\[
    \dist(x(t), \mathcal Z) \le C e^{-\gamma t} \dist(x(0), \mathcal Z) .
\]
\end{lemma}

\begin{proof}
We show that the distance to $\mathcal Z$ is halved within a time that does not depend on the initial point.
Otherwise, there are initial points from which this takes arbitrarily long.
We rescale the trajectories around zeros near these points such that the vector field becomes homogeneous in the limit, and we obtain a contradiction from the behavior of the limiting field.

\paragraph{Halving the distance suffices.}
Let $\Lambda$ be a Lipschitz constant of $f$, and let $d(t) = \dist(x(t), \mathcal Z)$ along a solution.
The distance between the solution and a fixed zero changes at a relative rate of at most $\Lambda$.
Applying this to the zero closest to the solution at the start or at the end of a time interval of length $s$ shows that $d$ changes at most by a factor $e^{\Lambda s}$, up or down, over this interval.
Suppose that for some $T > 0$ and every initial point outside $\mathcal Z$, the distance to $\mathcal Z$ is halved at some time in $[0, T]$.
We apply this repeatedly along a solution.
Each halving takes at least $(\log 2) / \Lambda$ units of time and at most $T$, so at least $t / T - 1$ of them are completed by time $t$, and hence
\[
    d(t) \le 2 e^{\Lambda T} e^{-(\log 2) t / T} d(0) .
\]

Suppose now that no such $T$ exists.
Then for every positive integer $j$, there is an initial point $x_j$ at a distance $r_j > 0$ from $\mathcal Z$ such that $d(t) > r_j / 2$ for all $t \le j$.
We pass to a subsequence along which $x_j$ converges.
Its limit is a zero.
Otherwise, the solution from the limit would at some time be closer to $\mathcal Z$ than a quarter of its initial distance, and by continuity, the solutions from $x_j$ would halve their distances by this time for all large $j$.
Hence $r_j \to 0$, and the points $e_j \in \mathcal Z$ closest to $x_j$ have the same limit as $x_j$.

\paragraph{Choosing the centers.}
Consider the finitely many hyperplanes that bound the pieces of $f$ and the polytope $X$.
They divide $X$ into cells, on each of which $f$ is affine.
We would like to rescale around $e_j$, but $e_j$ can be close to a hyperplane that does not contain it.
We therefore move $e_j$ to another zero $p_j$ with $\|p_j - e_j\| = O(r_j)$ such that each hyperplane either contains $p_j$ for all large $j$ or has a distance from $p_j$ that is large compared with $r_j$.

After passing to a subsequence, all $e_j$ lie in the same closed cell $Z$, and for each hyperplane, the ratio of its distance from $e_j$ to $r_j$ is either bounded or tends to infinity.
Since $f$ is affine on $Z$, the set $Z \cap \mathcal Z$ is a polytope, and $e_j$ is a convex combination of its vertices.
Let $\sigma(x)$ be the sum of the distances from $x$ to the hyperplanes with bounded ratios.
No hyperplane crosses the cell $Z$, so $\sigma$ is affine on $Z$, and $\sigma(e_j) = O(r_j)$.
Since $\sigma$ is nonnegative at all vertices, the vertices at which it is positive have a total weight of $O(r_j)$ in the convex combination.
We remove these vertices and rescale the remaining weights, which gives a zero $p_j$ with $\sigma(p_j) = 0$ and $\|p_j - e_j\| = O(r_j)$.
Thus all hyperplanes with bounded ratios contain $p_j$, and the distances of the others from $p_j$ are still large compared with $r_j$.

\paragraph{The limiting vector field.}
Let $\xi = (x - p_j) / r_j$.
In this coordinate, the solutions have the velocity $f(p_j + r_j \xi) / r_j$.
For any fixed ball of values of $\xi$ and all sufficiently large $j$, only the hyperplanes that contain $p_j$ meet the corresponding set of points $p_j + r_j \xi$.
Moreover, each affine function that gives $f$ on a cell containing $p_j$ vanishes at $p_j$.
Hence the feasible values of $\xi$ in this ball are those in a polyhedral cone $\mathcal K$, and the velocity equals $f_0(\xi)$, where the vector field $f_0$ is continuous on $\mathcal K$ and linear on each of finitely many polyhedral cones.
Neither $\mathcal K$ nor $f_0$ depends on $j$, since for all large $j$, the center $p_j$ lies on the same hyperplanes and on the same sides of the others.
In particular, $f_0(\alpha \xi) = \alpha f_0(\xi)$ for $\alpha \ge 0$.

Every solution of $\dot \xi = f_0(\xi)$ in $\mathcal K$ approaches the set of zeros of $f_0$.
To see this, fix one of the centers $p_j$ for large $j$ and a ball around it that meets only the hyperplanes that contain $p_j$.
If we multiply the initial value of $\xi$ by a small positive number, the whole solution is multiplied by the same number.
By the stability of $p_j$, the corresponding solution of $\dot x = f(x)$ then stays in a smaller ball with the same center.
It approaches $\mathcal Z$ by assumption, so it approaches zeros of $f$ in the larger ball, which correspond to zeros of $f_0$.

\paragraph{The contradiction.}
The rescaled initial points $\xi_j = (x_j - p_j) / r_j$ are bounded, so we can assume that they converge to some $\xi_0 \in \mathcal K$.
The solution of $\dot \xi = f_0(\xi)$ from $\xi_0$ comes within distance $1 / 4$ of a zero $\zeta$ of $f_0$ at some time $t_*$.
Consider a ball that contains $\zeta$ and this solution up to time $t_*$ in its interior.
For large $j$, the rescaled solution from $\xi_j$ follows the same equation in this ball, so at time $t_*$ it is within distance $1 / 2$ of $\zeta$.
Moreover, $p_j + r_j \zeta$ is a zero of $f$ for large $j$.
Thus the solution from $x_j$ is at distance less than $r_j / 2$ from $\mathcal Z$ at time $t_*$, which contradicts the choice of $x_j$ for $j \ge t_*$.
\end{proof}

\begin{proof}[Proof of \cref{cor:pa}]
We first verify the assumptions of \cref{lem:rates:pa}.

\paragraph{The best responses are piecewise affine.}
Player $i$'s best response minimizes the sum of a positive definite quadratic function, a polyhedral function, and a linear function whose coefficients are affine in the other players' actions.
We introduce an additional variable for the value of the polyhedral function, so that the objective becomes quadratic and all constraints become linear.
For a given set of binding constraints, the optimality conditions are linear equalities and inequalities in the best response, the additional variable, the multipliers, and the other players' actions.
Eliminating the multipliers and the additional variable shows that the graph of the best response is a finite union of polyhedra.
Each of these polyhedra is convex and contains at most one best response to given actions of the other players, so the best response is an affine function on its projection to these actions.
Thus the best responses are piecewise affine, and since they are also continuous, the vector field $f(x) = (a_i (b_i(x_{-i}) - x_i))_i$ satisfies the first assumption of \cref{lem:rates:pa}.
Its zeros are the Nash equilibria.

\paragraph{The distance to the limit.}
By \cref{thm:spectrum}, every trajectory converges to a Nash equilibrium.
Moreover, every equilibrium $e$ is Lyapunov stable.
Indeed, for class~(ii) we showed in \cref{app:thm:spectrum:proof} that the function $\frac12 (x - e)^\top D T^{-1} (x - e) + k G(x)$ is nonincreasing along trajectories for sufficiently large $k$, and this function is continuous, zero at $e$, and positive elsewhere.
Hence \cref{lem:rates:pa} bounds the distance to $\NE$.
Since $\|f(x)\|$ is at most a constant times $\dist(x, \NE)$, integrating the velocity from $t$ to infinity gives the bound on the distance to the limit.

\paragraph{The Nash gap.}
In this part, $C$ denotes a constant that depends only on the game, the speeds, and the utility units and may change from line to line.
We first show that $\dist(x, \NE) \le C \|f(x)\|$ on $X$.
We subdivide $X$ further, into finitely many polytopes on each of which every component of $f$ is affine and does not change its sign.
On each of these polytopes, the sum of the absolute values of the components of $f$ is affine.
We write $x$ as a convex combination of the vertices of its polytope.
As in the proof of \cref{lem:rates:pa}, the vertices that are not zeros of $f$ have a total weight of at most $C \|f(x)\|$.
If this is less than one, removing them gives a zero at distance at most $C \|f(x)\|$ from $x$.
If it is at least one, the bound holds since $X$ is bounded.

By strong concavity in the players' own actions, $\|f(x)\|^2 \le C R(x)$, so $\dist(x, \NE)^2 \le C R(x)$.
We next bound the derivative of a player's gain $g_i$.
By concavity and \eqref{eq:average}, the change in her own action decreases $g_i$ at a rate of at least $a_i g_i$.
Since the interactions are bilinear, the changes in the other players' actions contribute at most a constant times $\|b_i - x_i\| \|\dot x\|$ by the envelope theorem.
Hence the upper right derivative of $g_i$ is at most $-a_i g_i + C \|f(x)\|^2$.
If $\gamma_1$ is the exponent in the bound on the distance, then
\[
    \|f(x(t))\|^2 \le C \dist(x(t), \NE)^2
    \le C e^{-2 \gamma_1 t} \dist(x(0), \NE)^2 \le C e^{-2 \gamma_1 t} R(x(0)) .
\]
Integrating the bound on the derivative of $g_i$ therefore gives $R(x(t)) \le C e^{-\gamma t} R(x(0))$ for every $\gamma < \min\{2 \gamma_1, \amin\}$, where $C$ also depends on $\gamma$.
\end{proof}

\subsection{Monotone Games with Slow Convergence}\label{app:rates:null}

We complete the proof of \cref{thm:null} and give examples in which the Nash gap decays slowly.

\paragraph{A one-dimensional kernel.}
Suppose that $DF$ is locally Lipschitz in \cref{thm:null}.
We show that for all initial profiles sufficiently close to $e$,
\[
    G_a(x(t)) \le \frac{C}{(1 + t)^2} \big(\|x(0) - e\|^2 + G_a(x(0))\big) ,
    \qquad
    G_a(x(t)) = o(t^{-2}) .
\]
The first bound holds with the same constant $C$ for all these profiles, and the second one holds for each trajectory.

We use the calculation for \eqref{eq:null:Q} with $r = 0$, so that $Q = G_a$ and $v = \dot x$, and with $\psi_i = 0$ on $X_i$.
Instead of replacing the derivatives of $F$ along the segments from $x_i$ to $b_i$ by their values at $e$, we now replace them by their values at the current profile $x$.
Since $DF$ is Lipschitz, the error is at most a constant times $\|\dot x\|^3$, and $\dot x^\top DF(x) \dot x \ge 0$ by monotonicity.
Moreover, $\|\dot x\|^2 \le C G_a$ by strong concavity near $e$.
Hence
\[
    \dot G_a \le C \|\dot x\|^3 \le C' \|\dot x\| G_a .
\]
It follows that $G_a(x(t))$ is at most $G_a(x(s)) \exp(C' \int_s^t \|\dot x\|)$ for $s \le t$.
By \cref{thm:null}, the length of the trajectory is bounded, so $G_a(x(t)) \le C G_a(x(s))$ for all $s \le t$.
We take square roots and average over $s \in [t / 2, t]$, which gives
\[
    t \sqrt{G_a(x(t))} \le C \int_{t / 2}^t \sqrt{G_a(x(s))} \dd s .
\]
By \eqref{eq:null:int}, the right side is at most a constant times $\|x(0) - e\| + \sqrt{G_a(x(0))}$, which proves the first bound for $t \ge 1$.
For $t \le 1$, it follows from $G_a(x(t)) \le C G_a(x(0))$.
Since the integral in \eqref{eq:null:int} converges, the right side also tends to zero as $t \to \infty$, which proves the second bound.

\paragraph{The power cannot be increased.}
For no $\theta > 2$ is the Nash gap $O(t^{-\theta})$ in all these games, even for two players with scalar actions and polynomial utilities.
To see this, let both speeds be one, let the actions lie in $[-1, 1]$, and for an integer $m \ge 2$, let
\[
    u_i(x) = -x_i x_j - \frac{x_i^2}{2} - \frac{x_i^{2 m}}{2 m} \qquad (j \ne i) .
\]
The last term makes the game strictly monotone, and the symmetric part of $DF$ at the equilibrium $x = 0$ has a one-dimensional kernel.
The line of profiles $(s, -s)$ is invariant.
For $s > 0$, the first player's best response $b$ satisfies $b + b^{2 m - 1} = s$, so $\dot s = b - s = -b^{2 m - 1}$.
Since $b / s$ tends to one as $s$ tends to zero, $s$ is of order $t^{-1 / (2 m - 2)}$.
Each player's gain is of order $(b - s)^2 = b^{4 m - 2}$, and hence of order
\[
    t^{-(4 m - 2) / (2 m - 2)} = t^{-2 - 1 / (m - 1)} .
\]
As $m$ grows, the exponent tends to two.

\paragraph{A two-dimensional kernel.}
With three players and scalar actions, the Nash gap can decay much more slowly.
Consider again speeds of one, actions in $[-1, 1]$, and an integer $m \ge 2$.
With indices modulo three, let
\[
    u_i(x) = x_i \left[-\sum_{j \ne i} x_j + \frac{x_{i + 1} - x_{i - 1}}{2}\right]
    - \frac{x_i^2}{2} - \frac{x_i^{2 m}}{2 m} .
\]
The game is strictly monotone and has bilinear interactions, so every trajectory converges to the equilibrium $x = 0$ by \cref{thm:rosen}.
The symmetric part of $DF$ at zero is $\one \one^\top$, whose kernel has dimension two.
We show that there are trajectories with
\[
    \|x(t)\| = \Theta(t^{-1 / (2 m - 2)}) , \qquad
    \max_i g_i(x(t)) = \Theta(t^{-1 / (m - 1)}) .
\]

Write $x = q \one + y$ with $\sum_i y_i = 0$, and let $\rho = \|y\|$ and $(K y)_i = (y_{i + 1} - y_{i - 1}) / 2$.
The best response of player $i$ satisfies $b_i + b_i^{2 m - 1} = -2 q + y_i + (K y)_i$.
Hence as long as $|q| \le \rho$, we have
\[
    \dot q = -3 q + O(\rho^{2 m - 1}) , \qquad
    \dot y = K y + O(\rho^{2 m - 1}) .
\]
Since $K$ is skew-symmetric, it does not change the norm of $y$, so $|\dot \rho| \le C \rho^{2 m - 1}$.
We start at a profile with $q = 0$ and small $\rho > 0$.
The Nash gap is nonincreasing and vanishes only at the equilibrium, so the trajectory stays close to zero.
At any time with $|q| = \rho > 0$, the difference $|q| - \rho$ has a derivative of at most $-3 \rho + O(\rho^{2 m - 1}) < 0$, so $|q| \le \rho$ at all times.
Integrating the bound on $\dot \rho$ then gives $\rho(t) \ge c (1 + t)^{-1 / (2 m - 2)}$ for some $c > 0$.

For the upper bound, we use the Nash gap $G$ with unit weights.
Since $K$ is invertible on the vectors $y$ with $\sum_i y_i = 0$, the speed $\|\dot x\|$ is of order $\rho$.
Since the second derivatives of the utilities in the players' own actions lie between two negative constants and the best responses are in the interior, $G$ is of order $\|\dot x\|^2$ and hence of order $\rho^2$.
We apply the calculation for \eqref{eq:null:Q} again, with $r = 0$ and $\psi_i(x_i) = x_i^{2 m} / (2 m)$.
The other parts of the utilities have constant second derivatives, so this calculation has no error terms and gives
\[
    -\dot G \ge \sum_i B_i , \qquad
    B_i = \psi_i(x_i) - \psi_i(b_i) - \psi_i'(b_i) (x_i - b_i) .
\]
As a function of $(x_i, b_i)$, each $B_i$ is homogeneous of degree $2 m$, and it is positive unless $x_i = b_i$.
If $|x_i - b_i| = 1$, it tends to infinity as $|b_i|$ grows, so it is bounded below by a positive constant.
Thus $B_i \ge c |x_i - b_i|^{2 m} = c |\dot x_i|^{2 m}$ for some $c > 0$, and $-\dot G \ge c' G^m$ for some $c' > 0$.
Integrating this inequality gives $G = O(t^{-1 / (m - 1)})$.
Since $G$ is of order $\rho^2$ and $\|x\|$ is of order $\rho$, both claims follow.

\subsection{Sharp Rates for Contests and the Kelly Mechanism}\label{app:rates:kelly}

Consider the game in equation~\eqref{eq:contest} under the assumptions at the start of \cref{sec:inv:contest}, and fix a trajectory of equation~\eqref{eq:effort} that converges to a Nash equilibrium, such as the trajectories in \cref{thm:contest,thm:impact}.
The rate of convergence depends only on the behavior near the equilibrium, so we need further assumptions only there.

Let $x_i^*$ be player $i$'s impact at the equilibrium, let $S^* = \sum_i x_i^*$, and let $p_i = x_i^* / S^*$ be her share.
We call the players with positive equilibrium effort \emph{active} and the others \emph{inactive}.
We assume that for every active player, the functions $V_i$, $f_i$, and $c_i$ are three times continuously differentiable with positive first derivatives near her equilibrium share and effort.
We also assume that $V_i'(0+) < S^* C_i'(0+)$ for every inactive player, where $C_i$ is the cost of impact as in \cref{app:thm:contest:proof}.
In other words, her marginal utility at zero effort is strictly negative.
Finally, we assume that for some $H \ge 0$, one of the following two bounds on the curvature of the value functions holds for all active players,
\[
    \text{(i)}\quad -(1 - p_i) \frac{V_i''(p_i)}{V_i'(p_i)} \le H
    \qquad\text{or}\qquad
    \text{(ii)}\quad -p_i \frac{V_i''(p_i)}{V_i'(p_i)} \le H \le 1 .
\]
For power value functions $V_i(p) = v_i p^{\nu_i}$ with $0 < \nu_i \le 1$, inequality (ii) holds with $H = 1 - \min_i \nu_i$ for all equilibrium shares.

\begin{proposition}\label[proposition]{prop:kellyrate}
Let $\gamma = 2 / (2 + H)$ if $n = 2$, and $\gamma = \min\{1 / 2, 2 / (2 + H)\}$ if $n \ge 3$.
Under these assumptions, for all positive speeds, the distances of the efforts and of the impacts to their limits are $O(e^{-\gamma \amin t})$, and the Nash gap is $O(e^{-2 \gamma \amin t})$.
For each of the two curvature bounds, each $n \ge 2$, and each admissible $H$, no larger exponents hold for all such games and all speeds with a given minimum $\amin$, even if $f_i(y) = c_i(y) = y$ for all players.
\end{proposition}

\begin{proof}
We compute the slopes of the best responses at the equilibrium and apply the bounds of \cref{app:rates:linear}.

\paragraph{The linearization.}
Let $b_i$ be the impact of an active player's best response if the total impact of the other players is $s$.
Near the equilibrium, it satisfies the first-order condition
\[
    V_i'\Big(\frac{b_i}{s + b_i}\Big) \frac{s}{(s + b_i)^2} = C_i'(b_i) .
\]
Let $H_i = -(1 - p_i) V_i''(p_i) / V_i'(p_i)$.
Differentiating at the equilibrium, we find that the best response has the slope
\[
    k_i = \frac{(2 + H_i) p_i - 1}
    {(2 + H_i) (1 - p_i) + (S^*)^2 C_i''(x_i^*) / V_i'(p_i)} .
\]
The players adjust their efforts and not their impacts.
With $g_i = f_i^{-1}$, the impact of an active player changes at the rate
\[
    \dot x_i = a_i \, \frac{g_i(b_i(s_i)) - g_i(x_i)}{g_i'(x_i)} .
\]
To first order at the equilibrium, this rate is $a_i (b_i(s_i) - x_i)$, as if she adjusted her impact directly.

The best response of an inactive player is zero near the equilibrium, so from some time on, her effort is a constant times $e^{-a_i t}$.
Her impact is then $O(e^{-a_i t})$ as well, since $f_i'(0+)$ is finite.
Indeed, if it were infinite, we would have $C_i'(0+) = 0$ by the convexity of $c_i$, which contradicts our assumption on inactive players.

Let $z_i$ be the deviation of active player $i$'s impact from its limit.
If the efforts of the inactive players are zero, the linearization for the active players is \eqref{eq:rates:slopes}.
We now bound the quadratic forms in \eqref{eq:rates:forms} for the number $\gamma$ of the proposition.

\paragraph{Negative slopes.}
If $k_i < 0$, then $|k_i| \le 1 / (2 + H_i) \le 1 / 2$ by the formula for $k_i$, so $1 + k_i \ge 1 / 2$.
This is sufficient for $n \ge 3$, where $\gamma \le 1 / 2$.
For $n = 2$, both players are active, since a single player with positive effort could profitably reduce it.
A negative slope requires $p_i < 1 / (2 + H_i) \le 1 / 2$, so at most one of the two slopes is negative, and a group with a single player satisfies the bound for $\gamma = 1$.

\paragraph{Positive slopes under (i).}
We verify \eqref{eq:rates:positive} for $q \ge 2$ players with positive slopes.
Let $\beta = 2 + H$.
Each term in \eqref{eq:rates:positive} increases with $H_i$ and decreases with $C_i''(x_i^*)$.
We therefore replace $H_i$ by $H$ and $C_i''(x_i^*)$ by zero and obtain
\[
    \frac{k_i}{1 + k_i - \gamma} \le \frac{\beta p_i - 1}{\beta - 1 - \gamma \beta (1 - p_i)} .
\]
Since $k_i > 0$, each of these players has a share larger than $1 / \beta$, so $q < \beta$ and $\gamma \le 2 / \beta \le q / \beta < 1$.
If we let $\zeta = \beta p_i - 1$ and $D = (\beta - 1) (1 - \gamma) > 0$, then the right side is $\zeta / (D + \gamma \zeta)$.
Hence it is increasing and concave in $p_i$.
The shares of the $q$ players sum to at most one, so by Jensen's inequality, the sum of the right sides is at most $q$ times their value at $p_i = 1 / q$.
A short calculation shows that this is at most one if and only if $\gamma \le q / \beta$, which holds.

\paragraph{Positive slopes under (ii).}
In this case $H_i \le H (1 - p_i) / p_i$.
We insert this bound in the formula for $k_i$ and find that a positive slope satisfies
\[
    k_i \le \frac{p_i}{1 - p_i} h(p_i) , \qquad
    h(p) = 1 - \frac{1}{2 p + H (1 - p)} .
\]

Suppose first that $n \ge 3$, so $\gamma = 1 / 2$.
Since $h(p)$ increases with $H$ and equals $p / (1 + p)$ for $H = 1$, we have $k_i \le p_i^2 / (1 - p_i^2)$ and therefore
\[
    \frac{k_i}{1 / 2 + k_i} \le \frac{2 p_i^2}{1 + p_i^2} \le p_i .
\]
Summing over the players with positive slopes gives \eqref{eq:rates:positive}.

Suppose next that $n = 2$ and that both slopes are positive.
Then $H > 0$, since for $H = 0$ a positive slope requires $p_i > 1 / 2$.
Thus $\gamma < 1$, and \eqref{eq:rates:positive} is equivalent to $k_1 k_2 \le (1 - \gamma)^2$.
The two factors $p_i / (1 - p_i)$ multiply to one, and $h$ is concave and positive at both shares, so
\[
    k_1 k_2 \le h(p_1) h(p_2) \le h(1 / 2)^2 = \Big(\frac{H}{2 + H}\Big)^2 = (1 - \gamma)^2 .
\]

In all cases, the linearization has the exponent $\gamma \amin$.
We can use $\gamma = 1$ only if $n = 2$ and $H = 0$.
In this case $k_i$ has the sign of $2 p_i - 1$, so either both slopes are zero or none of them is, as required in \cref{app:rates:linear}.

\paragraph{The distance to the equilibrium.}
By our smoothness assumptions, the optimal impact of every active player is a twice continuously differentiable function of the total impact of her opponents near the equilibrium.
Hence the active players' deviations $z$ satisfy the linearized equation up to an error of order $\|z\|^2$ and an additional term $O(e^{-\amin t})$ from the inactive players.
There are inactive players only if $n \ge 3$, and then $\gamma \amin \le \amin / 2$.
Therefore \cref{lem:rates:linear}(i) gives $\|z(t)\| = O(e^{-\gamma \amin t})$.
Near positive efforts, the transformation between efforts and impacts is Lipschitz continuous in both directions, so the efforts converge with the same exponent.

\paragraph{The Nash gap.}
Near the equilibrium, the second derivative of an active player's utility in her own impact is strictly negative.
Her gain is therefore at most a constant times the squared distance between her impact and her optimal impact, which is $O(e^{-2 \gamma \amin t})$.
The best response of an inactive player is eventually zero, so her gain is at most her current cost, which is $O(e^{-a_i t})$.
Since inactive players exist only if $n \ge 3$, where $2 \gamma \le 1$, this is also $O(e^{-2 \gamma \amin t})$.

\paragraph{Sharpness.}
In all examples, let $f_i(y) = c_i(y) = y$, let all speeds equal $a$, and let the total equilibrium effort be one.
Since the utilities are concave, positive shares $p_i$ that sum to one form an equilibrium if $V_i'(p_i) (1 - p_i) = 1$ for these players and $V_i'(0+) < 1$ for all others.
Suppose that the linearization for the active players has an eigenvalue with real part $-r$.
If the inactive players start with zero bids, they keep bidding zero near the equilibrium.
For such initial profiles, \cref{lem:rates:linear}(ii) shows that no exponent larger than $r$ holds for the distance.
As in \cref{lem:rates:gains}, the Nash gap of these trajectories is comparable to the squared distance, since the linearization is invertible.
Hence no exponent larger than $2 r$ holds for the Nash gap.

Consider first two players with $p_1 = p_2 = 1 / 2$, $V_i'(1 / 2) = 2$, and $-V_i''(1 / 2) / (2 V_i'(1 / 2)) = H$, so that (i) and (ii) hold with equality.
Then $k_i = H / (2 + H)$.
If the two bids change by the same amount, this change decays in the linearization with exponent $a (1 - k_i) = 2 a / (2 + H)$.
Such value functions exist for both curvature bounds.
For (i), we take $V_i'$ proportional to $(1 - p)^H$.
For (ii) with $H < 1$, we take $V_i$ proportional to $p^{1 - H}$.
For $H = 1$, we use these functions with smaller values of $H$ that tend to one.
To extend the example to $n \ge 3$ players, we add players with $V_i(p) = v_i p$ and $v_i < 1$, who are inactive.

For $n \ge 3$, it remains to show that no exponent larger than $a / 2$ holds for the distance.
Suppose that two players have equilibrium share $\epsilon$ each and that the others split the rest, with $V_i(p) = p / (1 - p_i)$ for every player.
Then $H_i = 0$, and the two players with share $\epsilon$ have the slope $k_i = (2 \epsilon - 1) / (2 (1 - \epsilon))$.
The difference between their bids decays in the linearization with exponent $a (1 + k_i) = a / (2 (1 - \epsilon))$, which tends to $a / 2$ as $\epsilon$ tends to zero.
\end{proof}

\subsection{Congestion Games with Delays of Degree at Most Two}\label{app:rates:quadratic}

\begin{proof}[Proof of the rates in \cref{thm:future:loads} for quadratic delays]
We use the notation of \cref{app:thm:future:loads:proof}, in particular the function $D$ that measures the distance to the equilibrium.
We show that $D(x(t)) = O(e^{-\gamma t})$ for some $\gamma > 0$.
Since the derivative of a delay can vanish at the equilibrium, we cannot use the linearization.
Instead, we bound the integral of $D(x(t))$ over all times after $l$ by a constant times $D(x(l))$.
We have already bounded this integral by a constant times $M(l)$, the largest value of $D$ after time $l$.
We therefore have to show that $D$ cannot be much smaller at time $l$ than it is later.

\paragraph{The distance and the Nash gap.}
We first explain why it suffices to consider $D$.
If $D(x(t)) = O(e^{-\gamma t})$, then by the definition of $D$, the distance to the equilibrium is $O(e^{-\gamma t / 3})$, and it is $O(e^{-\gamma t / 2})$ if $J$ is empty.

For the Nash gap, let $K_i(w)$ be the cost of user $i$ without $C_i$ if her load vector is $w$ and the loads of the other users are $x_{-i}$.
By the definition of $P_i$, her gain is
\[
    K_i(x_i) - K_i(b_i) - (m_i^*)^\top (x_i - b_i) + P_i(x_i) - P_i(b_i) .
\]
Here $P_i(x_i) \le D(x)$ and $P_i(b_i) \ge 0$.
The other terms are a sum over the resources.
On a resource in $I$, both $|x_{ie} - b_{ie}|$ and the difference between the marginal cost and $m_{ie}^*$ on the segment from $b_i$ to $x_i$ are $O(\|x_I - p_I\|)$ by \eqref{eq:future:reply}, so the contribution is $O(D(x))$.
On a resource in $J$, we have $m_{ie}^* = 0$, and the contribution is at most the current cost of user $i$, which is $O(\sum_j x_{je}^3)$.
Hence the Nash gap is $O(D(x))$.

\paragraph{The velocities on $I$.}
Let $l$ be sufficiently large that from time $l$ on, the derivatives of the delays on $I$ are bounded below by a positive constant, at the current loads and at the loads after a user switches to her best response.
Then \eqref{eq:future:holder} shows that the best responses on $I$ are Lipschitz continuous in time.
To bound their derivatives, we divide \eqref{eq:future:holder} by the squared time difference and let this difference tend to zero.
On a resource in $J$, both $L_{ie}$ and the velocities of the loads are $O(D(x)^{1/3})$ in the limit by \eqref{eq:future:reply}.
Hence the right side is $O(D(x))$, and we obtain
\[
    \|\ddot x_I\|^2 + \|\dot x_I\|^2 \le C D(x) \qquad\text{at almost every time.}
\]

Now let $L > l$ and $B = \int_l^L D(x(t)) \dd t$.
We compare $\dot x_I(t)$ with $\delta v_I(t, y)$ for small $y$, since \eqref{eq:future:energy} bounds an integral of $v_I^2$.
Because $K(y, \cdot)$ has integral one and mean $y / \delta$, we have
\[
    \delta v_I(t, y) - \dot x_I(t)
    = \delta \int_0^\infty \big[x_I(t + s) - x_I(t) - s \dot x_I(t)\big] \, \partial_y K(y, s) \dd s .
\]
As a function of $t \in [l, L]$, the difference in square brackets has an $L^2$ norm of at most
\[
    C \min\{s^2, s\} \sqrt{B + M(l)} .
\]
For $s \le 1$, we write it as an integral of $\ddot x_I$ and use that $D(x(t)) \le M(l)$ for $t \in [L, L + 1]$.
For $s \ge 1$, we bound its three terms separately after subtracting $p_I$ from the loads, and we use that $\int_l^L D(x(t + s)) \dd t \le B + s M(l)$.
Moreover, the substitution $s = y \sigma$ shows that $\int_0^\infty \min\{s^2, s\} |\partial_y K(y, s)| \dd s \le C y^\delta$ for $0 < y \le 1$.
Hence for these $y$,
\[
    \|\delta v_I(\cdot, y) - \dot x_I\|_{L^2([l, L])} \le C y^\delta \sqrt{B + M(l)} .
\]

We square this inequality and average it over $0 < y < h$ with the weight $y^{-\delta}$, where $h \le 1$.
On $I$, the coefficient $\lambda_e + \beta_e U_e$ in \eqref{eq:future:energy} is bounded below by a positive constant, so
\begin{equation}\label{eq:rates:velocity}
    \int_l^L \|\dot x_I\|^2 \dd t
    \le C \big[h^{\delta - 1} M(l) + h^{2 \delta} (B + M(l))\big] .
\end{equation}
We insert this bound in \eqref{eq:future:integral}.
If $h$ is sufficiently small, we can absorb the term that contains $B$, and we obtain $B \le C M(l)$.
Letting $L$ tend to infinity gives
\[
    H(l) := \int_l^\infty D(x(t)) \dd t \le C M(l) .
\]

\paragraph{Bounding $D$ over one unit of time.}
We claim that
\begin{equation}\label{eq:rates:unit}
    D(x(t)) \le C D(x(l)) \qquad\text{for } l \le t \le l + 1 .
\end{equation}
By \eqref{eq:future:reply}, the derivatives of the squares and the cubes in $D(x)$ are at most $C D(x)$.
For the private costs, \eqref{eq:average} and Jensen's inequality give $P_i(x_i(t)) \le P_i(x_i(l)) + C \int_l^t D(x(s)) \dd s$.
Hence \eqref{eq:rates:unit} follows from Gronwall's inequality.
For $t \ge l + 1$, we apply \eqref{eq:rates:unit} from all times in $[t - 1, t]$ and average, which gives
\[
    M(l + 1) \le C H(l) .
\]

\paragraph{Bounding the integral by the current value.}
We now prove that $H(l) \le C D(x(l))$ for all sufficiently large $l$.
Suppose that this is false.
Then there are times $l_j \to \infty$ with $H(l_j) > 0$ and $D(x(l_j)) = o(H(l_j))$.
Let $M_j = M(l_j)$.
By \eqref{eq:rates:unit} and the bound on $M(l + 1)$, the number $M_j$ is at most a constant times $D(x(l_j)) + H(l_j)$.
Since also $H(l_j) \le C M_j$, the numbers $H(l_j)$ and $M_j$ are of the same order.
We choose $L_j > l_j$ such that $M(L_j) + H(L_j) = o(M_j)$.
By repeated use of \eqref{eq:rates:unit}, we have $D(x(l_j + s)) = o(M_j)$ for every fixed $s \ge 0$, and the same holds for $D(x(L_j + s))$.
Thus $D$ is small compared with $M_j$ near both ends of the interval $[l_j, L_j]$.

It follows that for these intervals, \eqref{eq:future:energy} holds with $o(M_j)$ on the right side.
To see this, recall that every error term in its proof comes from an end of the time interval.
We divide these terms by $M_j$ and show that they tend to zero.
In the proof of \eqref{eq:future:upper}, the terms $E(l_j, h)$ and $E(L_j, h)$ contain the private costs at the ends and during the $h$ units of time after them.
For fixed $h$, these costs are $o(M_j)$.
After division by $M_j$, the terms are at most $C \min\{h^2, h\}$, which is integrable with the weight $h^{-1 - \alpha}$, so their integrals tend to zero by dominated convergence.
The other error terms, including those in \cref{app:future:polynomial}, are integrals over $y$ with the weight $y^{-\delta}$, whose integrands are at most $C / (1 + y)$ after division by $M_j$.
For fixed $y$, the differences $u_i - p_i$ and the derivatives $v_i$ and $z_i$ at both ends are $o(M_j^{1/2})$ on $I$ and $o(M_j^{1/3})$ on $J$, since they depend on averages of the loads after this time.
Hence these integrals tend to zero as well.

As in \eqref{eq:rates:velocity}, but with $o(M_j)$ in place of the first $M(l)$, it follows for every fixed $h \in (0, 1]$ that
\[
    \int_{l_j}^{L_j} \|\dot x_I\|^2 \dd t \le o(M_j) + C h^{2 \delta} M_j ,
\]
where $C$ does not depend on $h$.
By \eqref{eq:future:integral}, the difference $H(l_j) - H(L_j)$ has the same bound.
We divide by $M_j$, let $j$ tend to infinity, and then let $h$ tend to zero.
This gives $H(l_j) = o(M_j)$, which contradicts that $H(l_j)$ and $M_j$ are of the same order.

\paragraph{Conclusion.}
For all large $l$, we have $H'(l) = -D(x(l)) \le -H(l) / C$, so $H$ decays exponentially.
Since $D(x(l + 1)) \le M(l + 1) \le C H(l)$, the same holds for $D(x(t))$.
\end{proof}

\subsection{Congestion Games with Delays of Degree at Most Three}\label{app:rates:cubic}

\begin{proof}[Proof of the rates in \cref{thm:future:loads} for cubic delays]
We use the notation of \cref{app:future:cubic}, where $\amax \le 4 \amin$.
As for quadratic delays, let $I$ be the set of resources on which the derivative of the delay is positive at the equilibrium load, and let $J$ be the set of the other resources, on which the equilibrium load is zero.
On a resource $e \in J$, let $q_e = 3$ if the quadratic coefficient of the delay is positive, and $q_e = 4$ otherwise.
Then the costs on this resource are of order $S_e^{q_e}$ for small loads.
Let
\[
    D(x) = \|x_I - p_I\|^2 + \sum_{e \in J, i} x_{ie}^{q_e} + \sum_i P_i(x_i) .
\]

\paragraph{Comparisons with the equilibrium.}
Near the equilibrium, \eqref{eq:future:reply}, \eqref{eq:future:velocity}, and \eqref{eq:future:integral} still hold if we replace the cubes by the powers $q_e$.
Indeed, on $I$, the derivative of a user's marginal cost in her own load is bounded below by a positive constant, and the quadratic form \eqref{eq:aload:C1} is uniformly positive definite since $g \le 2 < \gamma_n$.
On a resource in $J$, we have $m_{ie} b_{ie} \ge c \, b_{ie}^{q_e}$ for some $c > 0$.
The rest of the argument does not change.
As in \cref{app:rates:quadratic}, the Nash gap is $O(D(x))$ near the equilibrium, and \eqref{eq:rates:unit} holds for all sufficiently large $l$.
If $D(x(t)) = O(e^{-\gamma t})$, the distance to the equilibrium is $O(e^{-\gamma t / q})$, where $q$ is the largest of the numbers $2$ and $q_e$ for $e \in J$.

\paragraph{The integral of $D$.}
Let $l$ be sufficiently large and $L > l$, and let $D_l = D(x(l))$ and $M = \max_{l \le t \le L} D(x(t))$.
We first bound the right side of \eqref{eq:cubic:used}.
Its first two terms are at most $C D_l$.
The last sum contains the averages $y_i(l)$ of the velocities between the times $l$ and $L$, and we claim that it is at most $C \sqrt{D_l M}$.
On a resource in $I$, this holds since the difference between the marginal costs at $x(l)$ and at the equilibrium is $O(D_l^{1/2})$ and the velocities until time $L$ are $O(M^{1/2})$.
On a resource $e \in J$, the marginal costs at $x(l)$ are $O(D_l^{1 - 1 / q_e})$, and the velocities are $O(M^{1 / q_e})$.
Since $D_l \le M$ and $q_e \ge 2$, their product is again at most $C \sqrt{D_l M}$.
Together with \eqref{eq:future:integral}, this gives
\[
    \int_l^L D(x(t)) \dd t \le C \big(D_l + \sqrt{D_l M}\big) .
\]

The maximum $M$ has a bound of the same form.
If it is attained during the first unit of time after $l$, then $M \le C D_l$ by \eqref{eq:rates:unit}.
Otherwise, averaging \eqref{eq:rates:unit} over the unit of time before the maximum shows that $M$ is at most a constant times the integral.
In both cases $M \le C (D_l + \sqrt{D_l M})$, and hence $M \le C D_l$ with a larger constant.
Letting $L$ tend to infinity, we obtain $\int_l^\infty D(x(t)) \dd t \le C D_l$.
As at the end of \cref{app:rates:quadratic}, it follows that $D(x(t))$ decays exponentially.
\end{proof}

\subsection{Sharp Rates for User-Specific Affine Delays}\label{app:rates:affine}

Let $R < R_n$ in \cref{thm:affine}, and let $\lambda > 0$ be the number in \eqref{eq:affine:factor}.
Let $G$ be the Nash gap with weights $a_i$.
We show that
\[
    G(x(t)) \le e^{-2 \lambda \amin t} G(x(0)) , \qquad
    \|x(t) - x^*\| \le C \sqrt{G(x(0))} \, e^{-\lambda \amin t} ,
\]
where the constant $C$ depends only on the game and the speeds.

In the notation of \eqref{eq:agap:U10}, the matrix $D - M$ is the symmetric part of the matrix $J$ in \cref{app:affine}.
By \eqref{eq:affine:factor}, we therefore have
\[
    -\dot G \ge \lambda \, \dot x^\top D \dot x + \sum_i a_i^2 B_i .
\]
Since the costs are quadratic up to the convex functions $\psi_i$, the gains are
\[
    g_i = B_i + \tfrac12 (b_i - x_i)^\top D_i (b_i - x_i) .
\]
Moreover, $2 \lambda \le 1$.
Hence $-\dot G \ge 2 \lambda \amin G$, which proves the first bound.
The second one follows by integrating $\|\dot x\| \le C \sqrt G$.

\paragraph{Sharpness.}
We construct an example with $n$ users in which these exponents are attained when all speeds equal $a$.
Let $k = \lfloor n / 2 \rfloor$ and $l = n - k$.
The action of each user is given by one number $u_i \in [-1, 1]$, which determines her loads on all resources.
For every division of the users into $k$ users with the slope $R$ and $l$ users with the slope $1$, there are two resources with these slopes and with $A_{ie} = 0$.
Let $c$ be the vector in \eqref{eq:affine:dir} for these slopes, rescaled such that $\max_i |c_i| = 1$.
If $R = 1$, we let $c_i = 1$ for the first $k$ of these users and $c_i = -k / l$ for the others instead.
The loads of user $i$ on the two resources are $1 + c_i u_i$ and $1 - c_i u_i$.
Thus each action set is a line segment of nonnegative load vectors.

In the marginal costs with respect to $u_i$, the constant terms of the two resources cancel, so these marginal costs are linear functions of $u_1, \ldots, u_n$.
Since we use all divisions of the users, the coefficient of $u_i$ in the marginal cost of user $i$ is the same number $H > 0$ for all users, and the coefficients of $u_j$ with $j \ne i$ are all equal as well.
Suppose that all $u_i$ are equal to $u$.
On each resource, the loads then differ from one by $u$ times $c$ or $-c$, and \eqref{eq:affine:factor} holds with equality in this direction.
Since all users have the same marginal cost by symmetry, each of these marginal costs equals $\lambda H u$.
User $i$'s best response makes her marginal cost zero, so it is $(1 - \lambda) u$.
Therefore the profiles with equal $u_i$ are invariant under the dynamics, and on them $u(t) = u(0) e^{-\lambda a t}$, whereas each user's gain is $H \lambda^2 u(t)^2 / 2$.
Thus for every $n$ and every $R < R_n$, no larger exponents hold for all games of \cref{thm:affine} and all speeds with a given minimum.

For $R = R_n$, we have $\lambda = 0$, and the same example has a segment of equilibria.
Since $\lambda$ tends to zero as $R$ increases to $R_n$, no positive exponent holds for all $R < R_n$.

\subsection{Parallel Links with Different Travel Times without Congestion}\label{app:rates:links}

We prove the rates for \cref{thm:quartic}.
As in \cref{app:quartic}, let $\ell_e(S) = c_e + d_e S^r$, let $a = \amin$, and let $p$ be the equilibrium profile.
Let
\[
    \mu = \frac{a}{2 + (r - 1) / n} \quad\text{for equal demands,}\qquad
    \mu = \frac{7 a}{80} \quad\text{for } r = 4 \text{ and arbitrary demands.}
\]
We show that for all positive speeds, the distance to the equilibrium is $O(e^{-\mu t})$ and the Nash gap is $O(e^{-2 \mu t})$ on every trajectory that starts sufficiently close to the equilibrium.
This also proves local convergence for $r = 4$ and arbitrary demands and speeds.
In both cases of \cref{thm:quartic}, every trajectory converges to the equilibrium, so the same bounds hold for all initial profiles.

\begin{proof}
We consider the Nash gap with suitable weights and bound its derivative near the equilibrium.
On each link, let $P$ be the equilibrium total load, $S$ the current total load, and $g = \ell'$.
Let $I$ be the set of links with $P > 0$ if $r > 1$, and the set of all links if $r = 1$.
Let $J$ be the set of the other links.
The derivative $g(P)$ is positive on $I$ and zero on $J$.

\paragraph{The weights.}
On a link in $I$, let $h_i = (r - 1) p_i / P$, with $h_i = 0$ if $r = 1$.
We choose weights $w_i > 0$, the same for all links, such that for some $c > 0$, every vector $v$ with $Z = \sum_i v_i$ satisfies on each link in $I$
\begin{equation}\label{eq:quartic:local}
    \sum_i w_i v_i^2 + Z \sum_i w_i (1 + h_i) v_i \ge c \sum_i w_i v_i^2 .
\end{equation}
If the demands are equal, then all users have the same equilibrium load on each link, since the equilibrium is unique.
Hence all $h_i$ are equal, and \eqref{eq:quartic:local} holds with $w_i = c = 1$.

Suppose now that $r = 4$, and let $j$ be a user with the largest multiplier at the equilibrium.
As explained in \cref{app:quartic}, she has a largest load on every link.
We let $w_j = 2 / 5$ and $w_i = 1$ for $i \ne j$, and we show \eqref{eq:quartic:local} with $c = 7 / 16$.
Let $s_i = p_i / P$ on a given link, so $h_i = 3 s_i$.
Since $\sum_{i \ne j} s_i^2 \le s_j (1 - s_j)$, we have
\[
    \sum_i \frac{[w_i (1 + h_i) - 1]^2}{w_i}
    \le 9 \left[\frac25 \Big(s_j - \frac12\Big)^2 + s_j (1 - s_j)\right] \le \frac94 .
\]
The second term in \eqref{eq:quartic:local} is $Z^2 + Z \sum_i [w_i (1 + h_i) - 1] v_i$.
Completing the square in $Z$ and using the Cauchy--Schwarz inequality, we find that it is at least $-\frac{9}{16} \sum_i w_i v_i^2$, which proves the claim.

\paragraph{The displacements on $I$ bound all others.}
Let $u = x - p$ and $q = b - x$, and let the subscripts $I$ and $J$ denote the restrictions of these vectors to the links in $I$ and $J$.
We show that near the equilibrium,
\[
    \|u\| + \|q\| \le C \|q_I\| ,
\]
where $C$ here and below denotes a constant that can depend on the game and the speeds.
On a given link, let $m_i(x) = \ell(S) + x_i g(S)$ be the marginal cost of user $i$, and let $\widehat m_i = \ell(T_i) + b_i g(T_i)$ with $T_i = S + q_i$ be her marginal cost at her best response.
By the optimality of $b_i$ and of $p_i$,
\[
    \sum_{i, e} w_i (b_i - p_i) (\widehat m_i - m_i(p)) \le 0 .
\]
The terms for the links in $J$ are nonnegative, since $p_i = 0$ and $\widehat m_i \ge \ell(0) = m_i(p)$ there.
On the links in $I$, we replace $b_i$ by $x_i$ and $\widehat m_i$ by $m_i(x)$, which changes the sum by at most $C (\|u_I\| + \|q_I\|) \|q_I\|$.
To second order in $u$, the resulting sum is $g(P)$ times the left side of \eqref{eq:quartic:local} with $v = u$, summed over the links in $I$.
Hence $\|u_I\| \le C \|q_I\|$ near the equilibrium.
On the links in $J$, the loads $x_i$ and $b_i$ are nonnegative and the equilibrium loads are zero.
Since the total load of each user is the same at $x$, $b$, and $p$, her loads on $J$ at $x$ and at $b$ are at most a constant times $\|u_I\| + \|q_I\|$, which proves the claim.

\paragraph{The derivative of the Nash gap.}
Let $G = \sum_i w_i a_i g_i(x)$, where $g_i(x)$ is the gain of user $i$, and let $v_i = a_i q_i = \dot x_i$.
Let $r_i \ge 0$ be the amount by which her marginal cost $\widehat m_i$ on a link exceeds her multiplier, so $r_i b_i = 0$.
A bar denotes the average over the segment from $x_i$ to $b_i$ with the loads of the other users fixed.
In particular, $\overline g_i$ is the average of $g(S + s q_i)$ over $0 \le s \le 1$, and $\overline m_i'$ is the average of $g(S + s q_i) + (x_i + s q_i) g'(S + s q_i)$, which is the derivative of user $i$'s marginal cost in another user's load.
By the envelope theorem and since $\sum_e v_i \widehat m_i = -a_i \sum_e x_i r_i$,
\[
    -\dot G = \sum_{i, e} w_i a_i^2 x_i r_i
    + \sum_e \left[\sum_i w_i \overline g_i v_i^2 + Z \sum_i w_i \overline m_i' v_i\right] .
\]
On $I$, the averages $\overline g_i$ and $\overline m_i'$ differ from $g(P)$ and $g(P) (1 + h_i)$ by $O(\|u\|)$, since the best responses are Lipschitz continuous.
On $J$, both averages are $O(\|u\|^{r - 1})$, since a user's load is at most the total load.
Let $\theta = \min\{1, r - 1\}$ if $r > 1$ and $\theta = 1$ if $r = 1$, and let
\[
    B = \sum_{e \in I} \sum_i w_i g(P) v_i^2 .
\]
Since $B$ is at least a positive constant times $\|q_I\|^2$, it bounds the squared velocities on all links.
Hence \eqref{eq:quartic:local} gives
\[
    -\dot G \ge \sum_{i, e} w_i a_i^2 x_i r_i + (c - O(\|u\|^\theta)) B .
\]

\paragraph{Comparison with the Nash gap.}
We expand each user's cost at her best response.
The linear terms are $\sum_e \widehat m_i (x_i - b_i) = \sum_e x_i r_i$, and the second derivative in her own load is $2 g + x_i g'$, whose value at the equilibrium is $g(P) (2 + h_i)$.
Here $2 + h_i \le H$, where $H = 2 + (r - 1) / n$ for equal demands and $H = 5$ for $r = 4$.
It follows that for some $C_0 > 0$,
\[
    C_0 \|u\|^2 \le G \le \sum_{i, e} w_i a_i x_i r_i + \frac{H + O(\|u\|^\theta)}{2 a} B .
\]
The lower bound holds since the second derivatives on $I$ are bounded below by a positive constant and $\|q_I\|$ bounds $\|u\|$.
Since $2 c \le H$, we conclude that
\[
    \dot G \le \Big(-\frac{2 a c}{H} + O(\|u\|^\theta)\Big) G .
\]

Trajectories that start in a sufficiently small sublevel set of $G$ near the equilibrium stay there, and $G$ decays exponentially, first with a smaller exponent.
Then $\|u\|^\theta$ is integrable over time, so $G = O(e^{-2 a c t / H})$.
In both cases $a c / H = \mu$.
Since the weights are positive and $C_0 \|u\|^2 \le G$, this proves both bounds.
\end{proof}

\subsection{Delays with a Common Power and Several Cournot Markets}\label{app:rates:markets}

In \cref{thm:future:power,thm:future:markets}, let
\[
    \lambda = \frac{16 \amin}{9 (d + 1)} .
\]
We show that the distance to the equilibrium is $O(e^{-\lambda t / 2})$ and the Nash gap is $O(e^{-\lambda t})$.
We use the notation of \cref{app:thm:future:power:proof}.

\begin{proof}
We first bound the Nash gap $\mathcal G$ of the game with the transformed marginal costs, and we then compare it with the original Nash gap.

\paragraph{The transformed game.}
Completing the square in $W$ in \eqref{eq:future:strong} and using \eqref{eq:future:derivatives} gives the lower bound
\[
    \sum_i g_i w_i^2 - \frac14 \Big(\sum_i h_i w_i\Big)^2 \ge \frac89 \sum_i g_i w_i^2 .
\]
On the other hand, the derivative of the transformed marginal cost in the firm's own output, divided by $c_e$, is
\[
    1 + h + g = (2 + (d - 1) s) g \le (d + 1) g .
\]
Suppose first that the market has a positive total quantity at the equilibrium.
Near the equilibrium, the values of $g$ and $h$ on the segments from $x_i$ to $b_i$ differ from their equilibrium values by $O(\|x - x^*\|)$, since the best responses are Lipschitz continuous.
On the other markets, the best responses are zero, as shown in \cref{app:thm:future:power:proof}, so the outputs decay with exponent at least $\amin$ and all quadratic terms are $O(e^{-2 \amin t})$.

The gain of firm $i$ in the transformed game is $\sigma_i$ plus an integral of the second derivatives of its cost along the segment from $b_i$ to $x_i$.
By the bound on $1 + h + g$, we therefore have
\[
    \mathcal G \le \sum_i a_i \sigma_i + \frac{d + 1}{2 \amin} (1 + O(\|x - x^*\|)) \sum_e c_e \sum_i g_{ie} \xi_{ie}^2 + O(e^{-2 \amin t}) ,
\]
where $g_{ie}$ is the value of $g$ for firm $i$ in market $e$ at the equilibrium and the sum is over the markets with a positive total quantity at the equilibrium.
By \eqref{eq:future:local} and the first inequality, $-\dot{\mathcal G}$ is at least $\sum_i a_i^2 \sigma_i$ plus $\frac89 - O(\|x - x^*\|)$ times the same double sum.
Since $\lambda \le \amin$, comparing the two bounds gives
\[
    \dot{\mathcal G} \le (-\lambda + O(\|x - x^*\|)) \, \mathcal G + O(e^{-2 \amin t}) .
\]
We already know that $\|x - x^*\|$ decays exponentially, so $\mathcal G = O(e^{-\lambda t})$.
Integrating the velocities, which are $O(\sqrt{\mathcal G})$, gives the bound on the distance.

\paragraph{The original gains.}
It remains to show that near the equilibrium, the original Nash gap is $O(\mathcal G)$.
Consider firm $i$ with the total outputs $X$ at $x_i$ and $Y$ at $b_i$.
As in \cref{app:thm:future:power:proof}, let $M_e$ be the original marginal cost of market $e$ at $b_i$, and let $c$ be a subgradient of $C_i$ at $Y$ such that $b_i$ minimizes the linear function with the coefficients $M_e - (A - c)$.
We can choose $c$ in a bounded interval that does not depend on the profile.
Indeed, if $Y$ is an endpoint of the interval of feasible totals, there are subgradients of arbitrarily large absolute value.
However, we can replace $c$ by the closest point of a fixed interval that contains the finite one-sided derivatives of $C_i$ near $Y$ and all numbers $A - M_e$ near the equilibrium.
The new number is again a subgradient, and $b_i$ still minimizes the corresponding linear function.

We expand the original cost at $b_i$.
The second derivatives of the congestion part in the firm's own quantities are bounded, also near zero quantities, since $d \ge 1$.
Hence the original gain is
\[
    \sum_e [M_e - (A - c)] (x_{ie} - b_{ie}) + \int_Y^X (C_i'(r) - c) \dd r + O(\|x_i - b_i\|^2) .
\]
In the transformed game, the first two terms correspond to
\[
    \sigma_i = \sum_e [H(M_e) - H(A - c)] (x_{ie} - b_{ie})
    + \int_Y^X [H(A - c) - H(A - C_i'(r))] \dd r .
\]
All four of these terms are nonnegative, the sums by the optimality of $b_i$ and the integrals by the convexity of $C_i$.
The inverse of $H$ is Lipschitz continuous on bounded intervals.
Thus the first integral is at most a constant times the second one.

To compare the two sums, consider first a vertex of the feasible polytope in place of $x_i$.
Since the two linear functions increase and decrease along the same edges, there is a path from the vertex to a minimizing vertex along edges on which both functions decrease.
Along each edge, either one quantity changes or a quantity is transferred between two markets.
Hence the decrease of the first function along an edge is at most a constant times the decrease of the second one, again since the inverse of $H$ is Lipschitz continuous.
Adding these bounds along the path gives the bound for vertices, and taking convex combinations of vertices gives it for every feasible $x_i$.
If the total output is fixed, all edges are transfers and there are no integrals, and the same argument applies.

Finally, $\sigma_i$ and $\|x_i - b_i\|^2$ are $O(\mathcal G)$ near the equilibrium, as shown in \cref{app:thm:future:power:proof}.
Hence the original Nash gap is $O(\mathcal G)$.
\end{proof}

\subsection{Trading Post with CES Preferences}\label{app:rates:ces}

We first determine how the rate of convergence in part~(i) of \cref{thm:ces} depends on the number of buyers if they all have the same fairness parameter $\alpha$.
If $\alpha$ lies strictly between one and two, the exponent is bounded away from zero for all market sizes.
It can tend to zero as $\alpha$ tends to one and, for $\alpha = 2$, as the number of buyers grows.
We then give sharp exponents for parts~(ii) and~(iii).

\begin{proposition}\label[proposition]{prop:rates:ces}
Let $n \ge 2$ and $\amin > 0$.
Consider all markets with $n$ buyers who have the same fairness parameter $\alpha$, with any number of goods, any positive budgets, values, and initial bids, and any speeds with minimum $\amin$.
For $1 < \alpha \le 2$, the supremum of the exponents that hold in all these markets for the distance to the equilibrium is
\[
    \Theta\big(\amin \min\{\alpha - 1, \ 2 - \alpha + 1 / n\}\big)
\]
with absolute constants, and the supremum for the Nash gap is twice as large.
For $\alpha = 1$, no positive exponent holds in all these markets for either quantity, even if $n = 2$.
\end{proposition}

\begin{proof}
We first show that the linearization at the equilibrium determines the exponent.
We then bound its eigenvalues in all markets, and finally we construct markets in which the dynamics converge slowly.

\paragraph{Reduction to the linearization.}
We measure time such that $\amin = 1$, and we consider the linearization for changes of the bids that respect the budget constraints.
Near the equilibrium, the proof of part~(i) in \cref{app:thm:ces:proof} bounds the distance to the equilibrium by its initial value times a constant and a decaying exponential function.
The solutions of the linearization satisfy the same bound, so the largest real part of its eigenvalues is a negative number $-r_*$.
By \cref{lem:rates:linear}, every exponent smaller than $r_*$ holds for the distance in this market, and no exponent larger than $r_*$ holds for all initial profiles.
Near the equilibrium, each buyer's utility is strongly concave in her own bids, and the linearization is invertible.
By \cref{lem:rates:gains}, the Nash gap is therefore comparable to the squared distance, so the corresponding number for the Nash gap is $2 r_*$.
It remains to bound $r_*$ from below in all markets and to construct markets in which it is small.

\paragraph{The equations for an eigenvector.}
Let $1 < \alpha \le 2$.
We describe small changes of the bids by the changes of their logarithms.
For an eigenvector with the eigenvalue $\lambda$, let $h_{ij}$ be the change in the logarithm of buyer $i$'s bid on good $j$, and let $Y_{ij}$ be the resulting change in the logarithm of the other buyers' total bid on this good.
As in \eqref{eq:log}, let $c_i$ be minus the change in the logarithm of buyer $i$'s multiplier.
These numbers can be complex.

We consider one good and omit its index.
Let $p_i$ be buyer $i$'s equilibrium share, and let
\[
    H_i = \alpha + (2 - \alpha) p_i , \qquad \delta_i = \frac{1}{H_i} , \qquad
    \kappa_i = 1 - \delta_i , \qquad G_i = H_i - 1 .
\]
Since $1 < H_i \le 2$, we have $\delta_i \ge 1 / 2$, $\kappa_i \le 1 / 2$, and $G_i \le 1$.
By \eqref{eq:log}, the linearized dynamics give
\begin{equation}\label{eq:ces:mode}
    \Big(1 + \frac{\lambda}{a_i}\Big) h_i = \kappa_i Y_i + \delta_i c_i , \qquad
    Y = K h , \qquad
    K_{ik} =
    \begin{cases}
        p_k / (1 - p_i) & \text{if } k \ne i, \\
        0 & \text{if } k = i .
    \end{cases}
\end{equation}
The entries of each row of $K$ sum to one.
The number $c_i$ is the same for all goods.
By \eqref{eq:log}, it is the average over the goods of the numbers $-G_{ij} Y_{ij}$ with weights proportional to $m_{ij} = x_{ij}^* \delta_{ij}$.

Let $\Re \lambda = -r$.
It suffices to consider $r < 1 / 10$, since $\min\{\alpha - 1, 2 - \alpha + 1 / n\} \le 1$.
We scale the eigenvector such that the largest absolute value of all $h_{ij}$ and $c_i$ is one, and we let $\epsilon_i = 1 - |c_i|$.
Then
\[
    \min_i \epsilon_i \le 2 r .
\]
This is clear if $|c_i| = 1$ for some $i$.
Otherwise, $|h_{ij}| = 1$ for some $i$ and $j$.
Since $|1 + \lambda / a_i| \ge 1 - r$ and $|Y_{ij}| \le 1$, \eqref{eq:ces:mode} gives $1 - r \le \kappa_{ij} + \delta_{ij} (1 - \epsilon_i) = 1 - \delta_{ij} \epsilon_i$, and the claim follows from $\delta_{ij} \ge 1 / 2$.

Hence if $r$ is small, some $|c_i|$ is close to one.
This is possible only if the changes $Y_{ij}$ are on average almost opposite to $c_i$.
However, the other buyers respond to buyer $i$'s bids, so these changes depend in turn on $c_i$.
We quantify this effect on each good.

\paragraph{How the multipliers affect the totals.}
On one good, let $D_\delta$ and $D_\kappa$ be the diagonal matrices with the entries $\delta_i$ and $\kappa_i$, and let
\[
    P = K (I - D_\kappa K)^{-1} D_\delta .
\]
For $\lambda = 0$, solving \eqref{eq:ces:mode} gives $Y = P c$.
Thus $P_{ik}$ describes how a change in buyer $k$'s multiplier affects the total of the other buyers' bids that buyer $i$ faces.
Since $\kappa_i \le 1 / 2$, the inverse is the sum of a geometric series of nonnegative matrices, and its rows sum to at most two.
The rows of $P$ sum to one, since $(I - D_\kappa K) \one = D_\delta \one$.
Moreover, we have
\begin{equation}\label{eq:ces:balance}
    P_{ik} \ge \frac{p_k}{2} \quad (k \ne i) , \qquad
    p_i (1 - p_i) \delta_i P_{ik} = p_k (1 - p_k) \delta_k P_{ki} .
\end{equation}
The first bound follows from the first term of the series.
For the second identity, we note that $p_i (1 - p_i) K_{ik} = p_i p_k$ is symmetric in $i$ and $k$ for $i \ne k$.
Since $D_\kappa$ is diagonal, the same is true with $K D_\kappa K$ in place of $K$ and with every later term in the series for $K (I - D_\kappa K)^{-1}$.

\paragraph{An inequality for each good.}
Let $\beta = (\alpha - 1) / (100 \alpha)$, $\omega = \beta / 2$, and $e_i = \min\{\epsilon_i, \omega\}$.
For a buyer with $\epsilon_i \le \omega$, let $u_i = c_i / |c_i|$.
We claim that on every good
\begin{equation}\label{eq:ces:estimate}
    1 + G_i \Re(Y_i \overline{u_i})
    \ge (P e)_i - 2 r + \beta p_i + \frac{(2 - \alpha) (1 - p_i)}{4} .
\end{equation}
The average of the left side over the goods, with the weights $m_{ij}$, is exactly $\epsilon_i$.
On the right side, $(P e)_i$ is an average of the numbers $e_k$ of all buyers.
The last two terms are nonnegative, and they come from the buyer's own share and from the distance of $\alpha$ from two.

To prove the claim, let $D_i = 1 - |h_i|$ and
\[
    \Delta_i = \kappa_i |Y_i| + \delta_i |c_i| - |\kappa_i Y_i + \delta_i c_i| \ge 0 .
\]
Since $|Y_i| \le \sum_k K_{ik} |h_k|$, we have $1 - |Y_i| \ge (K D)_i$.
Taking absolute values in \eqref{eq:ces:mode} therefore gives
\[
    D \ge D_\kappa K D + D_\delta e + \Delta - r \one
\]
in every coordinate.
We move $D_\kappa K D$ to the left side and multiply by the nonnegative matrix $K (I - D_\kappa K)^{-1}$, whose rows sum to at most two.
Among the resulting terms with $\Delta$, we keep only $K D_\kappa K \Delta$.
Since $K_{ki} \ge p_i$ for $k \ne i$ and $\kappa_k \ge (\alpha - 1) / \alpha = 100 \beta$, we obtain
\[
    1 - |Y_i| \ge (K D)_i \ge (P e)_i - 2 r + 100 \beta p_i \Delta_i .
\]

If $G_i < 1 / 2$, $|Y_i| < 1 / 2$, or $\Re(Y_i \overline{u_i}) \ge 0$, then the left side of \eqref{eq:ces:estimate} is at least $1 / 2$.
The right side is at most $\omega + \beta + 1 / 4$, which is smaller.
Otherwise, $\kappa_i \ge 1 / 3$.
Since $\Delta_i$ is the difference of two numbers whose sum is at most two, it is at least half the difference of their squares, i.e.,
\[
    \Delta_i \ge \kappa_i \delta_i |c_i| \big(|Y_i| - \Re(Y_i \overline{u_i})\big) \ge \frac{1}{20} .
\]
Hence $1 - |Y_i| \ge X$ for $X = (P e)_i - 2 r + 5 \beta p_i$, and $X \le \omega + 5 \beta < 1 / 2$.
Since $1 - G_i = (2 - \alpha) (1 - p_i)$, we conclude that
\[
    1 + G_i \Re(Y_i \overline{u_i}) \ge 1 - G_i |Y_i|
    \ge 1 - G_i + G_i X = X + (2 - \alpha) (1 - p_i) (1 - X) ,
\]
which proves \eqref{eq:ces:estimate}.

\paragraph{Averaging over the goods.}
Let $R = 2 r$.
We first show that $R \ge \min\{\omega, (2 - \alpha) / 4\}$.
Suppose that $R < \omega$, and consider a buyer for whom $\epsilon_i$ is smallest.
Then $\epsilon_i \le R < \omega$, and $(P e)_i \ge \epsilon_i$ since the rows of $P$ sum to one.
Averaging \eqref{eq:ces:estimate} over the goods therefore gives $R \ge \min\{\beta, (2 - \alpha) / 4\}$, which proves the claim.

\paragraph{The number of buyers.}
This bound tends to zero as $\alpha$ tends to two.
We therefore also show that $R \ge \beta / (100 n)$.
Suppose that this is false, and order the buyers such that $\epsilon_1 \le \cdots \le \epsilon_n$.
We show by induction that all $\epsilon_i$ are small.
If $\epsilon_1, \ldots, \epsilon_k$ are small, then \eqref{eq:ces:estimate} implies that the average share of these $k$ buyers is small.
Their rows of $P$ then put a substantial part of their weight on the other buyers, and we use this to show that $\epsilon_{k + 1}$ is small as well.
For $k = n$, there are no other buyers, which gives a contradiction.

Consider a group $I = \{1, \ldots, k\}$ with $\epsilon_k \le \omega$, and let
\[
    W = \sum_{i \in I, j} m_{ij} , \qquad
    A = \sum_{i \in I, j} m_{ij} p_{ij} , \qquad
    B = \sum_{i \in I, j} m_{ij} \sum_{\ell \notin I} P_{i \ell, j} ,
\]
where $P_{i \ell, j}$ is the entry of $P$ for good $j$.
We have $m_{ij} = S_j p_{ij} \delta_{ij}$, where $S_j$ is the total equilibrium spending on good $j$.
Let $\theta = e_{k + 1} - \epsilon_k$ if $k < n$, and let $\theta = 0$ if $k = n$.
We claim that
\begin{equation}\label{eq:ces:sum}
    R W \ge \frac\beta2 A + \theta B .
\end{equation}
To prove this, we sum \eqref{eq:ces:estimate} over the buyers in $I$ and over the goods with the weights $m_{ij}$, and we subtract the left side.
The terms with $e$ then add up to the sum of $m_{ij} P_{i \ell, j} (e_\ell - e_i)$ over all $i \in I$, all goods $j$, and all buyers $\ell$.
The terms with $\ell \notin I$ contribute at least $\theta B$.
For two buyers $i$ and $\ell$ in $I$, the two corresponding terms need not cancel, since the weights $m_{ij} P_{i \ell, j}$ and $m_{\ell j} P_{\ell i, j}$ can differ.
By \eqref{eq:ces:balance}, if the first weight is the larger one, then their difference divided by the first weight is $(p_{ij} - p_{\ell j}) / (1 - p_{\ell j}) \le p_{ij}$.
Since $|e_i - e_\ell| \le \omega$, the pairs in $I$ therefore contribute at least $-\omega A$, and $\beta - \omega = \beta / 2$.
This proves \eqref{eq:ces:sum}.

It follows that $A / W \le 2 R / \beta < 1 / (50 n)$.
Let $s_j = \sum_{i \in I} p_{ij}$ be the combined share of the group.
By \eqref{eq:ces:balance} and the Cauchy--Schwarz inequality,
\[
    B \ge \frac12 \sum_{i \in I, j} m_{ij} (1 - s_j)
    \ge \frac12 \Big(W - \sum_j S_j s_j^2\Big)
    \ge \frac12 (W - 2 n A) > \frac W3 .
\]
For $k = n$, this is impossible, since then $B = 0$.
For $k < n$, \eqref{eq:ces:sum} gives $\theta \le 3 R$.
Since $\epsilon_1 \le R$, it follows by induction that $e_{k + 1} \le (1 + 3 k) R < \omega$ for every $k < n$.
Hence $\epsilon_{k + 1} = e_{k + 1} < \omega$ at every step, so we reach the contradiction at $k = n$.

\paragraph{The lower bound.}
If $\alpha \le 3 / 2$, the first bound on $R$ is at least a constant times $\alpha - 1$.
If $\alpha \ge 3 / 2$, then $\beta \ge 1 / 300$, so the larger of the two bounds on $R$ is at least a constant times $2 - \alpha + 1 / n$.
This proves the lower bound on $r$ in the proposition.

\paragraph{Slow convergence with two buyers.}
In all examples, the speeds are one.
We can prescribe any positive equilibrium bids, since all marginal utilities are equal to one if we choose the values $v_{ij} = S_j p_{ij}^\alpha / (1 - p_{ij})$.

Consider two buyers with the bids $(1 - q, q)$ and $(q, 1 - q)$ on two goods, where $0 < q < 1 / 2$.
Let $H_s$ and $H_l$ be the values of $H_i$ at the shares $q$ and $1 - q$.
If a buyer's smaller bid changes by the fraction $z$, her larger bid changes by the fraction $-q z / (1 - q)$.
Eliminating $c_i$ from \eqref{eq:log}, we find that the derivative of the logarithm of a buyer's optimal smaller bid with respect to the logarithm of the other buyer's smaller bid is
\[
    -\frac{(H_s - 1) q / (1 - q) + H_l - 1}{H_s + H_l q / (1 - q)} \longrightarrow -\frac1\alpha
    \qquad (q \downarrow 0) .
\]
This derivative is the same for both buyers.
Hence if their smaller bids change by opposite fractions, this change decays in the linearization with an exponent that tends to $1 - 1 / \alpha$.
For $\alpha = 1$, this limit is zero, which proves the last claim of the proposition.

\paragraph{Slow convergence with many buyers.}
To see the dependence on $n$ when $\alpha$ is close to two, we use the reference profile of the market with $L$ pairs of buyers and one further buyer in \cref{app:ces:upper}, where $L$ is even.
We only need the linearization at this profile, and the formulas that lead to \eqref{eq:aces:N10} also hold for $1 < \alpha \le 2$.
We first let $e$ tend to zero and then let $C$ tend to infinity.
In the rows $1, \ldots, L - 1$, we obtain $d_i \to 1 / \bar H$ and $g_i \to \alpha - 1$, where $\bar H = 1 + \alpha / 2$.
In the other two rows, $d_i = 1$, and the limits of $g_0$ and $g_L$ are $(\alpha - 1) / \alpha$ and $1 / 2$.
Thus in the limit, \eqref{eq:aces:N10} becomes
\[
    (1 + \bar H \lambda)^{L - 1} (1 + \lambda)^2 = -\frac{(\alpha - 1)^L}{2 \alpha} .
\]
Taking logarithms and dividing by $L$, we see that $\lambda$ is a solution if
\[
    \Big(1 - \frac1L\Big) \log(1 + \bar H \lambda) + \frac2L \log(1 + \lambda)
    = \log(\alpha - 1) + \frac{\ii \pi - \log(2 \alpha)}{L} .
\]
We regard $1 / L$ as a continuous parameter.
For $\alpha = 2$ and $1 / L = 0$, the equation holds at $\lambda = 0$, where the derivative of the left side with respect to $\lambda$ is two.
By the implicit function theorem, there is a solution with $|\lambda| = O(2 - \alpha + 1 / L)$ for all $\alpha$ near two and all sufficiently large $L$.

\paragraph{Positive values and additional buyers.}
In the last example, each buyer values only two goods.
To obtain a market with positive values, we fix $e$ and $C$, give each buyer a small positive bid on every other good, and adjust the budgets to the new sums of the bids.
We can also add buyers with arbitrarily small budgets who divide them among the goods in fixed positive proportions.
In both cases, the formula for $v_{ij}$ above gives values for which these bids form the equilibrium.
In \eqref{eq:log}, the new bids have vanishing weights both in the totals on the original goods and in the budget equations of the original buyers.
Since at least two buyers bid on every original good, the coefficients for the original bids converge to their previous values, and the coefficients for the new bids have finite limits.
We use each buyer's budget equation to eliminate the change of one of her bids.
For an additional buyer, the weights in this equation are the fixed proportions of her bids.
Hence in the limit, the linearization is block triangular, and the original linearization is one of the diagonal blocks.
Since eigenvalues are continuous, there are markets with positive values that have eigenvalues arbitrarily close to those that we computed.

We can now prove the upper bound.
If $\alpha$ is close to two and $n$ is large, we use the largest even $L$ with $2 L + 1 \le n$ and obtain exponents of order $2 - \alpha + 1 / n$.
In all other cases, $2 - \alpha + 1 / n$ is bounded below by a positive constant, and the example with two buyers and $n - 2$ additional buyers gives exponents of order $\alpha - 1$.
\end{proof}

\begin{proposition}\label[proposition]{prop:rates:ces:shares}
Suppose that condition~(ii) or~(iii) of \cref{thm:ces} holds, and let $A = \max_i \alpha_i$ and $\delta = 1 / \max\{6, A\}$.
Then the distance to the equilibrium decays with exponent $\delta \amin$, and the Nash gap decays with exponent $2 \delta \amin$.
For every $A \ge 6$, no larger exponents hold for all numbers of buyers, even if both conditions hold and every buyer has the fairness parameter $A$.
\end{proposition}

\begin{proof}
We show that near the equilibrium $x^*$, the profile of best responses is closer to $x^*$ than the current profile by a factor less than $1 - \delta$ in a suitable norm.
The argument is similar to the proof of convergence in \cref{app:thm:ces:proof}, but with quadratic functions in place of the function $V$.

Let $p_{ij}^*$ be the equilibrium shares and $R_{ij} = 1 - p_{ij}^*$.
We consider small changes of the bids to first order.
Let $X_{ij}$, $Y_{ij}$, and $Z_{ij}$ be the changes in the logarithms of the current bids, the other buyers' totals, and the optimal bids.
On one good, let $p = p_{ij}^*$, $R = 1 - p$, and $H = 2 + (\alpha_i - 2) R$.
By \eqref{eq:log}, we have
\[
    H Z_{ij} = (H - 1) Y_{ij} + c_i ,
\]
where $c_i$ is minus the change in the logarithm of buyer $i$'s multiplier, which is the same for all goods.
Let $q = 1 - \delta$.
With the same weights as in \eqref{eq:ces:shares}, we want to show that
\[
    \sum_j x_{ij}^* R_{ij} Z_{ij}^2 \le q^2 \sum_j x_{ij}^* R_{ij} Y_{ij}^2 .
\]

As in the proof of \eqref{eq:ces:shares}, we use that the changes of a buyer's optimal bids sum to zero, i.e., $\sum_j x_{ij}^* Z_{ij} = 0$.
Thus for every $d_i > 0$, the terms $2 d_i c_i Z_{ij}$ sum to zero with the weights $x_{ij}^*$.
By the formula for $H Z_{ij}$, we have
\[
    2 d_i c_i Z_{ij} - R (Z_{ij}^2 - q^2 Y_{ij}^2)
    = (2 d_i H - R) Z_{ij}^2 - 2 d_i (H - 1) Y_{ij} Z_{ij} + q^2 R Y_{ij}^2 .
\]
This quadratic form in $Y_{ij}$ and $Z_{ij}$ is positive definite if $2 d_i H > R$ and
\begin{equation}\label{eq:ces:choice}
    q^2 R (2 d_i H - R) > d_i^2 (H - 1)^2 .
\end{equation}
We show below that we can choose $d_i$ such that both conditions hold on every good.
Summing with the weights $x_{ij}^*$ then gives the bound that we want to show, with equality only if all $Y_{ij}$ and $Z_{ij}$ of buyer $i$ are zero.

We now sum over the buyers.
Since $Y_{ij} = \sum_{k \ne i} p_{kj}^* X_{kj} / R_{ij}$ is an average of the other buyers' changes, we can use \eqref{eq:ces:average} for these changes and the function $f(y) = y^2$.
Hence
\[
    \sum_{i, j} x_{ij}^* R_{ij} Z_{ij}^2
    \le q^2 \sum_{i, j} x_{ij}^* R_{ij} Y_{ij}^2
    \le q^2 \sum_{i, j} x_{ij}^* R_{ij} X_{ij}^2 .
\]
If $X \ne 0$, the first sum is strictly smaller than the last expression, since otherwise all $Y_{ij}$ would be zero and so would be this expression.

\paragraph{The choice of $d_i$.}
In the proof of convergence, we added the terms $(t_{ij} - 1) g_i(\mu_i)$.
To first order at the equilibrium, $g_i(\mu_i)$ changes by $d_i c_i$ with $d_i = -g_i'(1)$.
We use the same functions $g_i$ here, which determines $d_i$.

Suppose first that buyer $i$ receives at most three-quarters of every good.
As in part~(ii), let $g_i(\mu) = 1 - \mu^h$ with $h = 1 / \alpha_i$, so $d_i = h$ and $d_i H = R + 2 p h$.
Then $2 d_i H > R$, and the difference between the two sides of \eqref{eq:ces:choice} is concave in $h$.
Since $h \in [\delta, 1]$, it suffices to consider the endpoints of this interval.
At $h = \delta$, the difference equals
\[
    p \delta \big[2 R - (6 - 5 p) \delta + 4 R \delta^2\big] ,
\]
which is positive since $\delta \le 1 / 6$ and $2 R - (6 - 5 p) / 6 = 1 - 7 p / 6 > 0$.
At $h = 1$, it is at least $\frac{25}{36} (1 - p) (1 + 3 p) - p^2$, which is concave in $p$ and positive at $p = 0$ and $p = 3 / 4$.

Otherwise, condition~(ii) fails, so condition~(iii) holds.
Let $\rho_i$ be the smallest of the shares $R_{ij}$ of buyer $i$.
Since $\rho_i < 1 / 4$, \eqref{eq:ces:rivals} gives $R \le 2 \rho_i < 1 / 2$ on every good.
We choose $d_i = 1 / (\alpha_i - 2 + 1 / \rho_i)$ as in \eqref{eq:ces:sandwich}.
Then $0 \le H - R / d_i = 2 - R / \rho_i \le 1$ and $H \le 1 + A / 2$.
In particular, $2 d_i H > R$, and
\[
    \frac{d_i^2 (H - 1)^2}{R (2 d_i H - R)}
    = \frac{(H - 1)^2}{H^2 - (H - R / d_i)^2}
    \le \frac{H - 1}{H + 1} \le \frac{A}{A + 4} < q^2 .
\]
The last inequality follows from $A \le 1 / \delta$ and from $(1 + 4 \delta) (1 - \delta)^2 > 1$ for $0 < \delta \le 1 / 6$.
This proves \eqref{eq:ces:choice} in both cases.

\paragraph{The exponents.}
By compactness, there is some $q' < q$ such that the last bound on the sum of the $Z_{ij}^2$ holds with $q'$ in place of $q$ for all changes that respect the budget constraints.
In the linearized dynamics, $\dot X_{ij} = a_i (Z_{ij} - X_{ij})$, so the Cauchy--Schwarz inequality gives
\[
    \frac12 \ddt \sum_{i, j} \frac{x_{ij}^* R_{ij}}{a_i} X_{ij}^2
    \le -(1 - q') \sum_{i, j} x_{ij}^* R_{ij} X_{ij}^2 .
\]
Hence the solutions of the linearization decay with exponent $(1 - q') \amin$, which is larger than $\delta \amin$.
By \cref{app:thm:ces:proof}, all trajectories converge to $x^*$.
Therefore \cref{lem:rates:linear}(i) gives the exponent for the distance, and \cref{lem:rates:gains} gives the exponent for the Nash gap.

\paragraph{Sharpness.}
Consider $n$ identical buyers with the fairness parameter $A \ge 6$, two goods with equal values, and equal speeds.
At the equilibrium, every buyer spends half her budget on each good, so all shares are $1 / n$, and both conditions hold.
Suppose that all buyers make the same transfer from one good to the other.
Then $Y = X$ and $c_i = 0$ in \eqref{eq:log}, so this change decays in the linearization with exponent
\[
    r_n = \frac{\amin}{A + (2 - A) / n} .
\]
The profiles in which all buyers make the same bids are invariant under the dynamics.
Applying \cref{lem:rates:linear}(ii) on this set, we see that no exponent larger than $r_n$ holds for the distance.
By \cref{lem:rates:gains}, the Nash gap is comparable to the squared distance, so no exponent larger than $2 r_n$ holds for the Nash gap.
As $n$ tends to infinity, $r_n$ tends to $\amin / A = \delta \amin$.
\end{proof}

\subsection{Lottery Blotto with Two Battlefields}\label{app:rates:fields}

We now give sharp rates for \cref{cor:two,thm:equal}.
With two players, the rate depends on whether the limit is a multiple root of an equation for the equilibrium.
This can happen even if the budgets are equal.

\begin{proposition}\label[proposition]{prop:rates:fields}
Consider Lottery Blotto with two battlefields and any positive speeds.
\begin{enumerate}[label=(\roman*)]
\item Let $n = 2$, with arbitrary budgets.
At the limiting equilibrium in \cref{cor:two}, let $z$ be the ratio of the Lagrange multiplier of the second player's budget constraint to that of the first player's.
Then $z$ is a root of the equation
\begin{equation}\label{eq:fields:cubic}
    \sum_{j = 1}^2 \frac{v_{1j} v_{2j} (B_2 v_{1j} z - B_1 v_{2j})}{(v_{2j} + v_{1j} z)^2} = 0 ,
\end{equation}
which becomes cubic after clearing the denominators.
If $z$ is a simple root, the distance to the limit and the Nash gap decay exponentially.
If $z$ is a double root, the distance is $O(t^{-1})$ and the Nash gap is $O(t^{-4})$.
If $z$ is a triple root, the distance is $O(t^{-1/2})$ and the Nash gap is $O(t^{-3})$.
For a multiple root, these orders are exact for all trajectories that converge to the equilibrium, except for those on a single curve.
Both double and triple roots occur.
\item Let $n \ge 3$.
If no budget exceeds $1 / 3$, the distance to the equilibrium decays with exponent $\amin / 2$ and the Nash gap with exponent $\amin$.
Under the weaker condition~\eqref{eq:fields:budget}, for initial profiles close to the equilibrium, the distance decays with exponent $(1 - 1 / \sqrt 2) \amin$ and the Nash gap with exponent $2 (1 - 1 / \sqrt 2) \amin$.
In both cases and for each $n \ge 3$, no larger exponents hold for all such games and all speeds with a given minimum $\amin$.
\end{enumerate}
\end{proposition}

\begin{proof}
We first consider two players.
We then show that with at least three players, the conditions on the budgets rule out such slow convergence.

\paragraph{Two players: the set of equilibria.}
Let $x_j$ and $y_j$ be the expenditures of the two players on battlefield $j$, and let $T_j = x_j + y_j$.
By \cref{cor:two}, both players spend positive amounts on both battlefields at the limiting equilibrium.
For each player, we consider the difference between her marginal utilities on the two battlefields.
Near the equilibrium, it decreases strictly in her expenditure on the first battlefield, with a nonzero derivative, and it is zero at her best response.
Hence this difference is her velocity on the first battlefield times a smooth positive function.
To determine the order at which the velocities vanish, we can therefore study the marginal utilities.

We keep the total budget $B = B_1 + B_2$ fixed, but we also allow $B_1$ to vary.
As local coordinates for $(x_1, y_1, B_1)$, we can use $T_1$ and the ratios $z_j = x_j v_{2j} / (y_j v_{1j})$ for $j = 1, 2$.
Indeed, $T_1$ determines $T_2 = B - T_1$, and $z_j$ and $T_j$ determine $x_j$ and $y_j$.
The marginal utilities of the two players on battlefield $j$ are $L_j = v_{1j} y_j / T_j^2$ and $z_j L_j$.
Thus the profile is an equilibrium if and only if $L_1 = L_2$ and $z_1 = z_2$.
The differentials of these two equations are linearly independent, since for fixed $z_1$ and $z_2$, the difference $L_1 - L_2$ has a negative derivative in $T_1$.
Hence the equilibria for all values of $B_1$ form a smooth curve near the limiting equilibrium.

On this curve, let $z$ be the common value of $z_1$ and $z_2$, which is the ratio of the two multipliers.
The equation $L_1 = L_2$ shows that $T_j$ is proportional to $v_{1j} v_{2j} / (v_{2j} + v_{1j} z)$, so $z$ parametrizes the curve smoothly.
The first player's budget at the equilibrium with the parameter $z$ is
\[
    \widehat B_1(z) = \sum_j T_j \frac{v_{1j} z}{v_{2j} + v_{1j} z} .
\]
For the given budgets, $\widehat B_1(z) - B_1$ equals the left side of \eqref{eq:fields:cubic} divided by $\sum_j v_{1j} v_{2j} / (v_{2j} + v_{1j} z)$.

\paragraph{Two players: simple roots.}
Let $J$ be the matrix of the linearization at the limiting equilibrium.
If $z$ is a simple root, then $\widehat B_1'(z) \ne 0$, so the curve of equilibria is not tangent to the plane of profiles with the given budgets.
Thus the differentials of the two equations are linearly independent also on this plane, and $J$ is invertible.
Its trace is $-a_1 - a_2 < 0$, so it has no eigenvalue on the imaginary axis.
Hence every trajectory that converges to the equilibrium does so exponentially, even if the equilibrium is a saddle.

\paragraph{Two players: multiple roots.}
Suppose that $z$ is a root of multiplicity $r \in \{2, 3\}$.
Then the eigenvalues of $J$ are $0$ and $-a_1 - a_2$.
We add the equation $\dot B_1 = 0$ and consider a center manifold of class $C^4$ near the equilibrium, which contains all nearby equilibria~\cite[Theorem~5.1 and Section~5.2]{kuznetsov2004elements}.
On this manifold, we use the coordinates $(\xi, B_1)$, where $\xi$ is the product of a left eigenvector $\ell$ of $J$ for the eigenvalue zero and the displacement of $(x_1, y_1)$ from the equilibrium.
The dynamics on the manifold have the form $\dot \xi = g(\xi, B_1)$.

At the equilibrium, the derivative of $g$ in $B_1$ is not zero.
To see this, we note that the derivative of the velocity in $B_1$ is not in the range of $J$, since the two differentials above are linearly independent.
Hence its product with $\ell$ is not zero.
The point on the center manifold also changes with $B_1$, but this contributes nothing, since $\ell J = 0$.
Moreover, the curve of equilibria is tangent to the kernel of $J$, so $\xi$ parametrizes this curve as well.
Since $g$ vanishes on the curve, it is the product of $B_1 - \widehat B_1$ and a function that is not zero at the equilibrium.
Hence for the given budgets,
\[
    \dot \xi = c \, \xi^r + o(|\xi|^r) , \qquad c \ne 0 .
\]

Next, we consider trajectories that converge to the equilibrium but do not lie on the center manifold.
Let $u$ be the displacement from this manifold in the stable direction.
Since the manifold is invariant, we have $\dot u = (-a_1 - a_2 + o(1)) u$, so $u = O(e^{-\beta t})$ for some $\beta > 0$, and the equation for $\xi$ holds up to an error of this order.
Choose $0 < \delta < \beta / r$.
Whenever $|\xi| = e^{-\delta t}$, we have $|\dot \xi| = o(e^{-\delta t})$, so after some time, $|\xi|$ can only cross the decreasing function $e^{-\delta t}$ from below.

If $|\xi| \le e^{-\delta t}$ for all large $t$, we integrate the equation for $\xi$ from $t$ to infinity and insert the resulting bound repeatedly.
This shows that $\xi$, and hence the whole trajectory, converges with exponent $\beta$.
Such trajectories form the strong stable manifold of the equilibrium, a curve that is tangent to the eigenvector of $J$ for the eigenvalue $-a_1 - a_2$.
For all other trajectories, $|\xi| > e^{-\delta t}$ for all large $t$, so the error is $o(|\xi|^r)$.
Integrating the equation then gives $|\xi| = \Theta(t^{-1 / (r - 1)})$.

On these trajectories, the distance to the equilibrium is of order $|\xi|$, and the velocity is of order $|\xi|^r$.
Since the players' utilities are strongly concave in their own expenditures near the equilibrium, the Nash gap is comparable to the squared distance from the best responses, and hence to the squared velocity.
Thus it is of order $|\xi|^{2 r}$, which gives $t^{-4}$ for $r = 2$ and $t^{-3}$ for $r = 3$.

\paragraph{Two players: examples with multiple roots.}
For a double root, consider the values $(6, 1)$ and $(1, 6)$ in \cref{app:selection}.
With equal budgets, this game has three equilibria, which correspond to three different positive values of $z$.
Between two of these values, $\widehat B_1$ has a strict local extremum.
If we choose the first player's budget equal to this extremum and keep the total budget, the root has even multiplicity, so it is a double root.
The equilibrium then attracts trajectories from one side.

For a triple root, let both budgets be one, and let the values be $(u, 1)$ and $(1, u)$ with $u = 3 + 2 \sqrt 2$.
Then the cubic polynomial is a constant multiple of $(z - 1)^3$.
We show that the equilibrium attracts trajectories from both sides.
Let $x$ and $y$ now be the expenditures on the first battlefield, whose equilibrium values are $x_* = u / (1 + u)$ and $y_* = 1 - x_*$.
The first player's best response is
\[
    f(y) = \frac{2 \sqrt{u y}}{\sqrt{u y} + \sqrt{1 - y}} - y , \qquad
    f(y_* + s) = x_* + s - 4 \sqrt 2 \, s^2 + 24 s^3 + O(s^4) .
\]
The second player's best response is $h(x) = 1 - f(1 - x)$, and it follows that
\[
    f(h(x)) - x = -16 (x - x_*)^3 + O\big((x - x_*)^4\big) .
\]
On the center manifold, $y = h(x) + \eta(x)$ with $\eta(x_*) = \eta'(x_*) = 0$.
Since $\dot y = -a_2 \eta(x)$ there, we have $(h'(x) + \eta'(x)) \dot x = -a_2 \eta(x)$.
Eliminating $\eta$ from this equation and $\dot x = a_1 (f(y) - x)$ gives
\[
    \dot x = -\frac{16 a_1 a_2}{a_1 + a_2} (x - x_*)^3 + O\big((x - x_*)^4\big) .
\]
The program \texttt{blotto\_bounds.py} checks the factorization of the cubic polynomial and the two expansions.

\paragraph{At least three players: an auxiliary cost.}
We use the notation of \cref{app:thm:equal:proof}, where the total budget is one.
Let $x_i$ be player $i$'s expenditure on the first battlefield, $s_i$ that of her opponents, and $d_i$ her budget.
Without the constraint $0 \le x_i \le d_i$, her optimal expenditure is
\[
    \phi_i(s_i) = \frac{\sqrt{w_i s_i}}{\sqrt{w_i s_i} + \sqrt{1 - d_i - s_i}} - s_i ,
\]
and her best response $b_i$ is the point of $[0, d_i]$ closest to it.
If $\phi_i$ lies outside $[0, d_i]$ at the equilibrium, which we called a strict corner in \cref{app:thm:equal:proof}, then her best response is constant near the equilibrium, and we let $\phi_i$ be this constant instead.
Let $k_i$ be the derivative of $\phi_i$ at the equilibrium, which is larger than $-1 / 2$ by \eqref{eq:two:slopes}.

If $\phi_i$ equals zero or $d_i$ at the equilibrium, the best response need not be differentiable there.
We therefore compute with the auxiliary cost $(x_i - \phi_i(s_i))^2 / 2$, which has the same best response.
Let $z_i = \dot x_i$ and $Z = \sum_i z_i$, and let
\[
    N_i = (b_i - \phi_i) (x_i - b_i) , \qquad
    G = \sum_i c_i a_i \Big(N_i + \frac{(x_i - b_i)^2}{2}\Big) ,
\]
where the $c_i$ are positive weights.
The expression in parentheses is player $i$'s gain for the auxiliary cost, and $N_i \ge 0$ by the choice of $b_i$.
By the envelope theorem,
\[
    -\dot G = \sum_i c_i a_i^2 N_i
    + \sum_i c_i \big[z_i^2 - \phi_i'(s_i) z_i (Z - z_i)\big] .
\]

\paragraph{At least three players: the original gains.}
Near the equilibrium, $G$ is at most a constant times the squared distance to it.
Suppose that player $i$'s equilibrium expenditure is not a strict corner.
Then her original gain is an integral of the negative of her marginal utility over the segment between $b_i$ and $x_i$, and her auxiliary gain is the integral of $x - \phi_i$ over the same segment.
Both integrands are zero at $\phi_i$, and the derivative of the marginal utility is bounded above and below by negative constants.
Hence each of the two gains is at most a constant times the other.
If her equilibrium expenditure is a strict corner, then on every trajectory that converges to the equilibrium, $x_i - b_i$ and her original gain are eventually $O(e^{-a_i t})$.

\paragraph{At least three players: the quadratic form.}
For the players with $k_i \ne 0$, let $c_i = 1 / |k_i|$.
Suppose that the velocities of the players with $k_i = 0$ are zero, and replace the slopes $\phi_i'(s_i)$ by their equilibrium values $k_i$.
Then the second sum in $-\dot G$ equals $Q_+ + Q_-$ from \eqref{eq:rates:forms} with the velocities in place of the displacements.
For negative slopes, we have $c_i > 2$, and hence
\[
    Q_- = \sum\nolimits_- (c_i - 1) z_i^2 + \Big(\sum\nolimits_- z_i\Big)^2
    \ge \frac12 \sum\nolimits_- c_i z_i^2 .
\]
By \cref{app:thm:equal:proof}, there are at most two positive slopes, and at most one if no budget exceeds $1 / 3$.
If there is one, then $Q_+ = c_i z_i^2$.
If there are two, say $k_i$ and $k_l$, then $k_i k_l \le 1 / 2$ by \eqref{eq:fields:product}, and hence
\[
    Q_+ = c_i z_i^2 + c_l z_l^2 - 2 z_i z_l
    \ge \Big(1 - \frac{1}{\sqrt 2}\Big) (c_i z_i^2 + c_l z_l^2) .
\]
Thus $Q_+ + Q_-$ is at least $\gamma$ times the sum of $c_i z_i^2$ over the players with $k_i \ne 0$, where $\gamma = 1 / 2$ if no budget exceeds $1 / 3$, and $\gamma = 1 - 1 / \sqrt 2$ in general.

\paragraph{At least three players: local stability.}
Fix $\gamma'$ with $\gamma / 2 < \gamma' < \gamma$.
If we choose sufficiently large weights for the players with $k_i = 0$, then near the equilibrium, the second sum in $-\dot G$ is at least $\gamma' \sum_i c_i z_i^2$, where the sum is over all players.
Since $c_i z_i^2 = c_i a_i^2 (x_i - b_i)^2$ and $2 \gamma' \le 1$, it follows that $\dot G \le -2 \gamma' \amin G$.
Integrating the velocities, which are $O(\sqrt G)$, we see that trajectories that start sufficiently close to the equilibrium stay in this neighborhood, and that
\[
    \|x(t) - x^*\| \le C \|x(0) - x^*\| e^{-\gamma' \amin t} .
\]

\paragraph{At least three players: the exponent.}
Consider a trajectory that converges to the equilibrium, and let $a = \amin$.
If $k_i = 0$, then Taylor's theorem shows that player $i$'s best response differs from its equilibrium value by $O(e^{-2 a \gamma' t})$.
Since $2 \gamma' > \gamma$, both her displacement from the equilibrium and her velocity are therefore $O(e^{-a \gamma'' t})$ for some $\gamma'' > \gamma$.

Let $G_1$ be the part of $G$ that belongs to the players with $k_i \ne 0$.
In its derivative, the terms that contain the velocities of the other players are $O(\sqrt{G_1} \, e^{-a \gamma'' t})$.
Replacing the slopes $\phi_i'(s_i)$ by their equilibrium values changes the remaining terms by $O(G_1 e^{-a \gamma' t})$.
Whenever $G_1 > 0$, we therefore have
\[
    \ddt \sqrt{G_1}
    \le \big(-a \gamma + C e^{-a \gamma' t}\big) \sqrt{G_1} + C e^{-a \gamma'' t} .
\]
Integrating this inequality gives $\sqrt{G_1} = O(e^{-a \gamma t})$.
Hence all velocities are $O(e^{-a \gamma t})$, which proves the bound on the distance.
The gains of the players with $k_i = 0$ are $O(e^{-2 a \gamma t})$ as well.
Indeed, they are at most quadratic in the distance to the equilibrium, or they are $O(e^{-a t})$ at strict corners, and $2 \gamma \le 1$.
This proves the bound on the Nash gap.

\paragraph{Sharpness under condition~\eqref{eq:fields:budget}.}
Let all speeds be one, let $0 < B < \sqrt 2 - 1$ and $A = (1 - B) / (1 + B)$, and divide the remaining budget $A B$ among the other $n - 2$ players.
Then \eqref{eq:fields:budget} holds with equality.
As in the last part of the proof of part~(ii) in \cref{app:thm:equal:proof}, we can prescribe an equilibrium.
We let the first two players spend $\epsilon$ and $B - \epsilon^2$ on the second battlefield and the others nothing, and we choose the relative values such that the expenditures of the first two players are interior best responses and those of the others are strict corners.
For fixed $B$ and $\epsilon \downarrow 0$, \eqref{eq:two:slopes} gives
\[
    k_1 \sim \frac{1 - 2 B}{B (1 - B)} \, \epsilon , \qquad
    k_2 \sim \frac{B (1 - B)}{2 \epsilon} .
\]
Hence $k_1 k_2$ tends to $(1 - 2 B) / 2$, which is close to $1 / 2$ if $B$ is small.
Near the equilibrium, the other players' best responses do not change.
If only the first two players change their expenditures, the linearization has the eigenvalue $-(1 - \sqrt{k_1 k_2})$.
By \cref{lem:rates:linear}(ii), no larger exponent than $1 - \sqrt{k_1 k_2}$ holds for the distance, and by \cref{lem:rates:gains}, the Nash gap on these trajectories is comparable to the squared distance.

\paragraph{Sharpness if no budget exceeds $1 / 3$.}
Let all budgets be $1 / n$, and let all speeds equal $a$.
We prescribe an equilibrium with total spending $Q$ on the first battlefield, where the first two players spend $\epsilon Q$ each and the others split the rest equally.
For small $Q$ and $\epsilon$, all expenditures are positive on both battlefields, and we choose the relative values such that they are best responses.
As $Q$ and $\epsilon$ tend to zero, \eqref{eq:two:slopes} shows that $1 + k_i \to 1 / 2$ for the first two players.
If their expenditures change by opposite amounts, this change decays in the linearization with exponent $a (1 + k_i)$, which tends to $a / 2$.
By the lower bound on the quadratic form, the linearization is invertible.
The claim now follows from \cref{lem:rates:linear,lem:rates:gains} as before.
\end{proof}

\subsection{Lottery Blotto with Proportional Values}\label{app:rates:balanced}

Consider Lottery Blotto with values $v_{ij} = w_i v_j$ and total budget one, and let
\[
    \gamma = 1 \quad\text{if } n = 2 , \qquad
    \gamma = \frac{1}{2 (1 - \min_i B_i)} \quad\text{if } n \ge 3 .
\]
We show that for all positive speeds, the equilibrium is locally attracting.
Moreover, along every trajectory that converges to it, including all trajectories in \cref{thm:balanced}, the distance to the equilibrium is $O(e^{-\gamma \amin t})$ and the Nash gap is $O(e^{-2 \gamma \amin t})$.

\begin{proof}
We use the expenditures $y_{ij}$ per unit of value from \cref{app:balanced}, for which $y_{ij} = B_i$ at the equilibrium.
Let $s_{ij} = \sum_{k \ne i} y_{kj}$ and $r_{ij} = s_{ij} / (1 - B_i)$.
Near the equilibrium, all best responses are positive, so player $i$'s best response is $\sqrt{\tau_i r_{ij}} - s_{ij}$, where $\tau_i$ is determined by her budget.
At the equilibrium, $r_{ij} = \tau_i = 1$.
The average of $r_i$ over the battlefields is always one, so $\tau_i$ does not change to first order.
Hence on every battlefield, the linearization has the form \eqref{eq:rates:slopes} with the slopes
\[
    k_i = \frac{1}{2 (1 - B_i)} - 1 = \frac{2 B_i - 1}{2 (1 - B_i)} .
\]

At most one of these slopes is positive, so $Q_+$ in \eqref{eq:rates:forms} satisfies the bound for the exponent $\amin$.
If $n \ge 3$, then $1 + k_i = 1 / (2 (1 - B_i)) \ge \gamma$ for every player, so $Q_-$ satisfies the bound for $\gamma \amin$.
If $n = 2$, then either the two slopes have opposite signs or both are zero, so all bounds hold for $\gamma = 1$.
Hence the linearization has the exponent $\gamma \amin$.
The claims follow from \cref{lem:rates:linear}(i) and from \cref{lem:rates:gains}, since the equilibrium is in the relative interior.
\end{proof}

\paragraph{Sharpness.}
Let all speeds equal $a$.
If $n = 2$ and the budgets are equal, both slopes are zero, and all displacements decay in the linearization exactly with exponent $a$.
If $n \ge 3$ and two players have the smallest budget, a change of their expenditures by opposite amounts decays exactly with exponent $\gamma a$.
In both cases, \cref{lem:rates:linear}(ii) shows that no larger exponent holds.
In particular, the best exponent for equal budgets is $\amin n / (2 (n - 1))$.
If the two smallest budgets are equal and tend to zero, the exponent $\gamma a$ tends to $a / 2$, so for each $n \ge 3$, no exponent larger than $\amin / 2$ holds for all budgets.

\subsection{Lottery Blotto with Nearly Proportional Values}\label{app:rates:values}

The bound \eqref{eq:values:13} in \cref{thm:values} holds from the start and with absolute constants.
Once the expenditures are close to the equilibrium, we can give the sharp exponents.

\begin{proposition}\label[proposition]{prop:rates:values}
Consider values as in \cref{thm:values}, where the absolute constant $\epsilon$ is sufficiently small.
Then the equilibrium is locally attracting for all positive speeds.
Along every trajectory that converges to it, the distance to the equilibrium is $O(e^{-\amin t / 2})$ and the Nash gap is $O(e^{-\amin t})$.
For each $n \ge 3$, no larger exponents hold for all these games and all speeds with a given minimum $\amin$, even if the values are proportional.
\end{proposition}

\begin{proof}
We use the units and the notation of \cref{app:values:setup}.
Thus we regard the equilibrium totals $v_j^\star$ as probabilities, and the total $S^\star$ is one on every battlefield.
By the third bound in \eqref{eq:values:1}, which holds for all budgets, player $i$'s equilibrium winning probability $x_i^\star$ differs from $B_i$ by $O(\epsilon)$ on every battlefield.

If all budgets are at most $2 / 3$, then all winning probabilities at the equilibrium are smaller than $3 / 4$, so $\sum_i x_i^\star / (1 - x_i^\star) < 4$ on every battlefield.
In this case, the claims follow from \cref{lem:blotto:log}(ii).

Suppose now that player $g$ has more than two-thirds of the total budget.
Then the last sum can be larger than four because of the term for player $g$.
We therefore use the gains for the logarithmic marginal utilities in \cref{app:blotto:log} only for the other players, and for player $g$, we use a quadratic function of her velocity.

\paragraph{Notation.}
Let $w = 1 - x_g^\star$ be the total equilibrium expenditure of the other players on a battlefield.
By \eqref{eq:values:1}, player $g$ spends a positive amount on every battlefield at the equilibrium, and
\begin{equation}\label{eq:values:big}
    \E[w] \, \E[1 / w] = 1 + O(\epsilon) , \qquad
    H := \max_{i \ne g} x_i^\star \le \frac13 + O(\epsilon) ,
\end{equation}
where the maximum is also over the battlefields.
Indeed, $w = (1 - B_g) / \bar\theta_g$, and the other budgets are smaller than $1 / 3$.

Let $z_i = \dot x_i$ be the velocities in these units, and let $Y = \sum_{i \ne g} z_i$ and $Z = Y + z_g$.
Since the budgets are fixed, all velocities have expectation zero.
For a function $h$ on the battlefields, let
\[
    \|h\|_w^2 = \E[w h^2] , \qquad \Pi h = h - \frac{\E[w h]}{\E[w]} .
\]
Thus $\Pi$ is the projection that removes constants and is orthogonal in the inner product with weight $w$.
Let $d$ be the distance to the equilibrium.
Since the best responses are Lipschitz continuous near the equilibrium, all velocities are $O(d)$.

\paragraph{The player with the largest budget.}
Near the equilibrium, player $g$'s best response is positive on every battlefield, so by \eqref{eq:agap:R1},
\[
    z_g = a_g (f(s_g) - S) , \qquad
    f(s) = \frac{\sqrt{\theta_g s}}{\E \sqrt{\theta_g s}} .
\]
Since $f(w) = 1$, the product $\theta_g w$ is constant, and hence the derivative of $f$ at $w$ in the direction $h$ is $\frac12 (h / w - \E[h / w])$.
Let $V_g = \|\Pi z_g\|_w^2 / a_g$.
The constant $\E[Y / w]$ is orthogonal to $\Pi z_g$, and $\E[\Pi z_g \cdot Y] = \E[z_g Y]$ since $\E Y = 0$.
Differentiating $V_g$ therefore gives
\[
    -\dot V_g - a_g V_g
    = 2 \, \E[w \, \Pi z_g \, \Pi Z] - \|\Pi z_g\|_w^2 - \E[z_g Y] + O(d \|z\|^2) ,
\]
where $\|z\|^2 = \sum_i \E z_i^2$.

\paragraph{The other players.}
For the players $i \ne g$, let $G_i$ be their gains in the game with logarithmic marginal utilities, and let $V_c = \sum_{i \ne g} a_i G_i$.
We can compute the derivative of $V_c$ as in \eqref{eq:agap:L3}.
In that formula, we write $Z^2 = \sum_i Z z_i$ and keep only the terms for these players.
We then expand around the equilibrium, where $S = 1$, and obtain
\[
    -\dot V_c - \sum_{i \ne g} a_i^2 G_i
    = \E \Big[\sum_{i \ne g} A_i (z_i^2 - Z z_i) + Z Y\Big] + O(d \|z\|^2) , \qquad
    A_i = \frac{x_i^\star}{1 - x_i^\star} .
\]
The terms $N_i$ for zero expenditures appear in $-\dot V_c$ and in $\sum_{i \ne g} a_i^2 G_i$ with the same coefficients, so they cancel.
In particular, we do not have to differentiate the best responses of these players.

\paragraph{The quadratic form.}
Let $V = V_g + V_c$.
We add the last two equations and insert $\Pi z_g = \Pi Z - \Pi Y$ and $z_g = Z - Y$.
Up to an error $O(d \|z\|^2)$, the number $-\dot V - a_g V_g - \sum_{i \ne g} a_i^2 G_i$ equals
\[
    Q = \|\Pi Z\|_w^2 + \big(\E Y^2 - \|\Pi Y\|_w^2\big)
    + \E \sum_{i \ne g} A_i (z_i^2 - Z z_i) .
\]
We show that $Q \ge 0$.
The difference in parentheses is nonnegative, since $w \le 1$.
For the last term, we have $\sum_{i \ne g} A_i \le w / (1 - H)$, and $z_i^2 - Z z_i \ge -Z^2 / 4$ by completing the square.
Hence this term is at least $-\E[w Z^2] / (4 (1 - H))$.

To compare it with the first term, we use that $\E Z = 0$.
For any constant $\omega$, we have $\E[w Z] = \E[(w - \omega) Z]$.
We choose $\omega = 1 / \E[1 / w]$ and apply the Cauchy--Schwarz inequality, which gives
\[
    \E[w Z]^2 \le \E\Big[\frac{(w - \omega)^2}{w}\Big] \, \E[w Z^2]
    = \Big(\E[w] - \frac{1}{\E[1 / w]}\Big) \, \E[w Z^2] ,
\]
and hence
\[
    \|\Pi Z\|_w^2 = \E[w Z^2] - \frac{\E[w Z]^2}{\E[w]}
    \ge \frac{\E[w Z^2]}{\E[w] \, \E[1 / w]} .
\]
By \eqref{eq:values:big}, the last fraction is at least $\E[w Z^2] / (4 (1 - H))$ if $\epsilon$ is sufficiently small.
Thus $Q \ge 0$.

\paragraph{The rates.}
The same lower bound applies to $z_g$, and by the formula for the gains $G_i$ in the proof of \cref{lem:blotto:log}, it follows that $V \ge c \|z\|^2$ for some $c > 0$ near the equilibrium.
Since $a_g V_g + \sum_{i \ne g} a_i^2 G_i \ge \amin V$, we conclude that
\[
    \dot V \le (-\amin + C d) V .
\]
The equilibrium is unique, so $V$ is positive at all other profiles.
Hence trajectories that start in a small sublevel set of $V$ near the equilibrium stay there, and the equilibrium is locally attracting.

Along a trajectory that converges to the equilibrium, $V$ decays exponentially, first with the exponent $\amin / 2$.
Integrating the velocities shows that $d$ decays exponentially as well.
Then $C d$ is integrable, and we obtain $V = O(e^{-\amin t})$.
Integrating the velocities again gives the bound on the distance.
Player $g$'s original gain is at most a constant times $\|z_g\|^2$, since her best response is positive on every battlefield.
By \cref{lem:blotto:log}(i), the original gains of the other players are at most a constant times $G_i$.
This proves the bound on the Nash gap.

The exponents are sharp by the last example in \cref{app:rates:balanced}, in which the two smallest budgets are equal and tend to zero.
\end{proof}

\subsection{Lottery Blotto with Two Players and Bounded Disagreement}\label{app:rates:disagreement}

\begin{proposition}\label[proposition]{prop:rates:disagreement}
In \cref{thm:disagreement}, let
\[
    h = \frac{\sqrt\Gamma + 1 / \sqrt\Gamma - 2}{4} .
\]
The distance to the equilibrium decays with exponent $(1 - h) \amin$, and the Nash gap decays with exponent $2 (1 - h) \amin$.
For each $\Gamma \in [1, 2]$, no larger exponents hold for all games with this disagreement and all speeds with a given minimum $\amin$.
\end{proposition}

\begin{proof}
We use the notation of \cref{app:thm:disagreement:proof}, where both budgets are one.
We first compute the linearization at the equilibrium $(x^*, y^*)$ and then rescale the first player's displacement such that the two players' interactions become small.

\paragraph{The linearization.}
Let $k_j = x_j^* / y_j^*$ and $S_j = x_j^* + y_j^*$.
We divide the changes of both players' expenditures on battlefield $j$ by $S_j$, and we use the inner product with the weights $S_j$.
By the budget constraints, all changes have weighted mean zero.

At an interior best response, the first player spends $d \sqrt{v_j y_j} - y_j$ on battlefield $j$, where $d$ is determined by her budget.
If $d$ were fixed, the derivative of this expression would multiply the opponent's change on battlefield $j$ by $(k_j - 1) / 2$.
The change of $d$ adds a constant after we divide by $S_j$, so it subtracts the weighted mean.
For the second player, we obtain the same formulas with $1 / k_j$ in place of $k_j$.

\paragraph{The interaction of the two players.}
Let $\rho = \sqrt{\min_j k_j \, \max_j k_j}$, and divide the first player's change by $\rho$.
We consider the sum of the two squared norms, each divided by twice the player's speed.
In its derivative under the linearized dynamics, the terms that contain the changes of both players come from both best responses.
Together, they are the inner product of the first player's change with the second player's change multiplied on battlefield $j$ by
\[
    \frac{1}{2} \Big(\frac{k_j}{\rho} + \frac{\rho}{k_j} - \rho - \frac1\rho\Big) ,
\]
since subtracting the mean does not affect the inner product with a change of mean zero.

The ratio $k_j$ is proportional to $v_j / w_j$, and since the budgets are equal, $\min_j k_j \le 1 \le \max_j k_j$.
Hence both $k_j / \rho$ and $\rho$ lie between $1 / \sqrt\Gamma$ and $\sqrt\Gamma$.
Therefore the factors above have absolute values of at most $2 h$, and the inner product is at most $h$ times the sum of the two squared norms.
It follows that the sum of the squared norms divided by the speeds decays with exponent $2 (1 - h) \amin$.

The equilibrium is in the relative interior, since both players spend positive amounts on every battlefield.
Thus \cref{lem:rates:linear}(i) gives the exponent for the distance.
Since the linearization is invertible and the utilities are strongly concave in the players' own expenditures near the equilibrium, \cref{lem:rates:gains} gives the exponent for the Nash gap.

\paragraph{Sharpness.}
Consider two battlefields, equal speeds, and the values $(\sqrt\Gamma, 1)$ and $(1, \sqrt\Gamma)$.
At the equilibrium, $k_1 = \sqrt\Gamma = 1 / k_2$ and $S_1 = S_2$, so the slopes of both best responses are $(k_1 + k_2 - 2) / 4 = h$.
If both players shift the same amount from one battlefield to the other, this change decays in the linearization exactly with exponent $(1 - h) \amin$.
By \cref{lem:rates:linear}(ii), no larger exponent holds for the distance, and by \cref{lem:rates:gains}, no exponent larger than $2 (1 - h) \amin$ holds for the Nash gap.
\end{proof}

\subsection{Cournot Competition with Positive Limiting Output}\label{app:rates:cournot}

We give sharp rates for \cref{thm:cournot} if $n > \nu$.
As in \cref{prop:kellyrate}, two firms behave differently from three or more.
Under the assumptions of the next proposition and for $0 < \nu \le 1$, the best exponent for the outputs is $2 \amin / (3 - \nu)$ for two firms and $\amin / 2$ for three or more.
If $\nu > 1$, firms with large market shares can slow down the convergence.
For example, if $\nu$ is an integer with $2 \le \nu < n$, then $\nu$ firms can supply almost the whole market and adjust their outputs very slowly in the same direction.

\begin{proposition}\label[proposition]{prop:rates:cournot}
In \cref{thm:cournot}, let $0 < \nu < n$, and let $S^*$ be the total output at the equilibrium.
Suppose that the cost functions are three times continuously differentiable near positive equilibrium outputs and that $c_i'(0) > P(S^*)$ for every firm that produces nothing at the equilibrium.
Let
\[
    T = \min\left\{2, \max\left\{0, \ 1 - \nu + \frac{(\nu + 1) (n - 2)}{\nu}\right\}\right\} , \qquad
    \gamma_- = \frac{2}{2 + T} ,
\]
and let $\gamma_+$ be the minimum of one and of those of the following numbers whose conditions hold:
\[
    \begin{array}{ll}
        (\nu - \lfloor \nu \rfloor) / (\nu - 1) & \text{if } \nu \ge 2 , \\[3pt]
        (q - \nu) / (2 - (\nu + 1) / q) & \text{if there is an integer } q \ge 2 \text{ with } \nu < q < \nu + 1 .
    \end{array}
\]
Let $\gamma = \min\{\gamma_-, \gamma_+\}$.
\begin{enumerate}[label=(\roman*)]
\item If $\gamma > 0$, the distance to the equilibrium decays with exponent $\gamma \amin$.
The Nash gap decays with exponent $2 \gamma \amin$ if all firms produce at the equilibrium, and with exponent $\min\{2 \gamma, 1\} \amin$ in general.
\item If $\gamma = 0$, both quantities still decay exponentially in every game.
\end{enumerate}
No exponent larger than $\gamma \amin$ for the distance or $2 \gamma \amin$ for the Nash gap holds for all costs and all speeds with a given minimum $\amin$, even if all firms produce at the equilibrium.
\end{proposition}

\begin{proof}
We compute the slopes of the firms' best responses and apply the bounds of \cref{app:rates:linear}.

\paragraph{The linearization.}
Let $p_i = x_i^* / S^*$ be the market shares at the equilibrium.
We call a firm active if $p_i > 0$.
The marginal revenue $P(S^*) (1 - \nu p_i)$ of an active firm equals its marginal cost, which is positive, so $p_i < 1 / \nu$.
Let $k_i$ be the slope of firm $i$'s best response in the total output of the other firms, which is zero for inactive firms.
Differentiating the first-order condition, we find for the active firms that
\[
    k_i = \frac{(\nu + 1) p_i - 1}{2 - (\nu + 1) p_i + C_i} , \qquad
    C_i = \frac{(S^*)^{\nu + 1} c_i''(x_i^*)}{A \nu} \ge 0 .
\]
The denominator is positive, since $p_i \le 1$ and $p_i < 1 / \nu$.
The linearization is \eqref{eq:rates:slopes}, so it suffices to bound the two forms in \eqref{eq:rates:forms}.

\paragraph{Positive slopes.}
If only one slope is positive, $Q_+$ satisfies the bound for the exponent $\amin$.
Suppose that $q \ge 2$ slopes are positive, and let $0 \le \gamma' < 1$.
Since $C_i \ge 0$, the condition \eqref{eq:rates:positive} for the exponent $\gamma' \amin$ holds if
\[
    \sum\nolimits_+ \frac{(\nu + 1) p_i - 1}{1 - \gamma' [2 - (\nu + 1) p_i]} \le 1 .
\]
With $\zeta = (\nu + 1) p_i - 1 > 0$, each term equals $\zeta / (1 - \gamma' + \gamma' \zeta)$, so it is increasing and concave in $p_i$.
The mean share of these $q$ firms is at most $\min\{1 / q, 1 / \nu\}$.
By Jensen's inequality, it therefore suffices that the condition holds if all $q$ shares equal this number.

If $q \le \nu$, this gives $q \le \nu - (\nu - 1) \gamma'$, and the strongest condition, for $q = \lfloor \nu \rfloor$, is that $\gamma'$ is at most the first entry in the definition of $\gamma_+$.
If $q > \nu$, then $q < \nu + 1$, since each positive slope requires $p_i > 1 / (\nu + 1)$.
In this case, the condition is that $\gamma'$ is at most the second entry.
If the first entry is zero, then $\nu$ is an integer, and for $\gamma' = 0$ the condition can hold with equality only for $q = \nu$.
In a given game, however, the mean share of these firms is strictly smaller than $1 / \nu$, so the condition holds for some $\gamma' > 0$.

\paragraph{Negative slopes.}
If only one slope is negative, $Q_-$ satisfies the bound for the exponent $\amin$.
Suppose that $l \ge 2$ slopes are negative, and let $t_i = 1 - (\nu + 1) p_i$ for these firms, so $|k_i| \le t_i / (1 + t_i) \le 1 / 2$.
By \eqref{eq:rates:forms}, $Q_-$ is at least $1 - \theta$ times $\sum_- z_i^2 / |k_i|$, where $\theta$ is the positive part of
\[
    \frac{\sum_- z_i^2 - (\sum_- z_i)^2}{\sum_- z_i^2 / |k_i|} .
\]
We always have $\theta \le 1 / 2$, which is what we need if $T = 2$.
Suppose that $T < 2$.
The other $n - l$ firms supply at most the fraction $(n - l) / \nu$ of the market, so
\[
    \sum\nolimits_- t_i \le l - (\nu + 1) \Big(1 - \frac{n - l}{\nu}\Big)
    \le 1 - \nu + \frac{(\nu + 1) (n - 2)}{\nu} \le T .
\]
In particular, $T > 0$, since each $t_i$ is positive.
By the Cauchy--Schwarz inequality, the denominator above is at least $\sum_- z_i^2 + (\sum_- |z_i|)^2 / T$.
Moreover, separating the positive and the negative $z_i$ gives
\[
    2 \sum\nolimits_- z_i^2 \le \Big(\sum\nolimits_- |z_i|\Big)^2 + \Big(\sum\nolimits_- z_i\Big)^2 .
\]
From these two bounds, we obtain $\theta \le T / (2 + T)$, i.e., $1 - \theta \ge \gamma_-$.

\paragraph{The rates.}
Combining the bounds for the two groups, we see that the linearization has the exponent $\gamma \amin$ if $\gamma > 0$, and some positive exponent if $\gamma = 0$.
We have $\gamma = 1$ only for $n = 2$ and $\nu = 1$.
In this case, both firms are active, since every share is less than $1 / \nu = 1$, and either both slopes are zero or none of them is, as required in \cref{app:rates:linear}.
From some time on, the best response of an inactive firm is zero, so its output decays with exponent $a_i$, which is larger than $\gamma \amin$ since $\gamma < 1$ if there is an inactive firm.
Now \cref{lem:rates:linear}(i) gives the bound on the distance.

For an active firm, the denominator in the formula for $k_i$ is a constant multiple of the absolute value of the second derivative of its profit in its own output, so this derivative is negative.
Near the equilibrium, the firm's gain is therefore at most a constant times the squared distance to its best response.
The gain of an inactive firm is $O(e^{-a_i t})$, since its best response is eventually zero.
This proves the bounds on the Nash gap.

\paragraph{Sharpness.}
In all examples, let the speeds be equal.
We prescribe positive shares that sum to one and are smaller than $1 / \nu$, and we let $S^* = 1$.
By \cref{app:thm:cournot:proof}, these outputs form the equilibrium if firm $i$'s marginal cost at its output is $M_i = A (1 - \nu p_i)$.
Unless we specify the costs, they are linear.

For $\gamma_-$ with $T > 0$, we let two firms have equal shares, so that $t_1 = t_2$.
If $T = 2$, then $n - 2 \ge \nu$, and we let these two shares tend to zero, so $t_1$ tends to one.
If $T < 2$, we let the other $n - 2$ shares tend to $1 / \nu$ from below, so $t_1$ tends to $T / 2$.
If the two identical firms change their outputs by opposite amounts, this change decays in the linearization with exponent $\amin / (1 + t_1)$, which tends to $\gamma_- \amin$.

For the first entry in the definition of $\gamma_+$, we let $q = \lfloor \nu \rfloor$ shares tend to $1 / \nu$ from below.
For the second entry, we let $q$ shares tend to $1 / q$, or be equal to it if $q = n$.
The other firms divide the rest of the market equally.
To make the slopes of their best responses tend to zero, we choose the marginal costs $c_i'(x) = M_i (1 + (x / p_i)^r) / 2$ for these firms, where $r$ is a large integer.
In the limit, the linearization is block triangular.
If the $q$ leading firms change their outputs by the same amount, this change decays in their block with exponent $\amin (1 - (q - 1) k)$, where $k$ is the limit of their slopes.
Inserting the shares gives the two entries, including the value zero.
For $n = 2$ and $\nu = 1$, we use equal shares, for which both slopes are zero.

By the continuity of eigenvalues and by \cref{lem:rates:linear}(ii), no exponent larger than $\gamma \amin$ holds for the distance.
In these examples, all firms are active, so by \cref{lem:rates:gains}, the Nash gap is comparable to the squared distance.
Hence no exponent larger than $2 \gamma \amin$ holds for the Nash gap.
\end{proof}

\paragraph{Inactive firms.}
The additional bound of $\amin$ on the exponent of the Nash gap is necessary if some firm produces nothing at the equilibrium, which is possible only if $n - 1 > \nu$.
In this case, suppose that $n - 1$ firms have the constant marginal cost $A (1 - \nu / (n - 1))$ and that the last firm has a constant marginal cost larger than $A$.
At the equilibrium, the first $n - 1$ firms share a total output of one equally.
If all outputs are positive initially and all speeds equal $\amin$, the last firm's gain from producing nothing is eventually of order $e^{-\amin t}$.

\section{Finite Calculations Verified by Computer}\label{app:checks}

Some proofs use finite calculations, such as checking the signs of polynomial coefficients, that we verify by computer.
The table below lists these calculations and the programs, which are in the directory \texttt{checks} of the supplementary material.
The indicated sections explain how the proofs use the results.

All programs use exact arithmetic with integers and rational numbers, and those that compute with intervals round the endpoints outward.
Some of them use the library SymPy.
They have to be run with Python~3 with assertions enabled, from the directory that contains \texttt{checks}, for example by \texttt{python3 -B checks/market\_cap.py}.
We tested them with Python 3.14.6 and SymPy 1.14.0.

\begin{center}\small
\renewcommand{\arraystretch}{1.1}
\begin{tabularx}{\linewidth}{@{}lY@{}}
\toprule
Program & Calculation\\
\midrule
\texttt{polynomial\_costs.py} & Nonnegativity of $41$ polynomials for congestion games with equal speeds (\cref{app:thm:loads:proof})\\\addlinespace[3pt]
\texttt{quadratic\_lags.py} & Polynomial inequalities for quadratic delays and different speeds (\cref{app:future:polynomial})\\\addlinespace[3pt]
\texttt{cubic\_speed.py} & Polynomial inequalities for cubic delays and speeds within a factor of four (\cref{app:future:cubic})\\\addlinespace[3pt]
\texttt{routing\_contraction.py} & Leading principal minors for three users and three links (\cref{app:route:many})\\\addlinespace[3pt]
\texttt{quartic\_links.py} & Polynomial inequalities for parallel links with quartic delays (\cref{app:quartic})\\\addlinespace[3pt]
\texttt{two\_goods.py} & Signs of Bernstein coefficients for two battlefields and budgets of at most one-third (\cref{app:thm:equal:proof})\\\addlinespace[3pt]
\texttt{blotto\_bounds.py} & Identities and numerical bounds for two players with bounded disagreement (\cref{app:thm:disagreement:proof}), and the calculations for multiple roots (\cref{app:rates:fields})\\\addlinespace[3pt]
\texttt{market\_unique.py} & Solution of the equations for $c_{\rm stat}$ and the inequalities for uniqueness (\cref{app:shares:uniqueness})\\\addlinespace[3pt]
\texttt{market\_cap.py} & Decimal bounds on $c_{\rm dyn}$ and $c_{\rm stat}$ (\cref{app:shares:numbers})\\\addlinespace[3pt]
\texttt{blotto\_hopf.py} & Signs of the cubic coefficients for Lottery Blotto (\cref{app:thm:cycle:blotto:proof}), and the derivative of the Nash gap for logarithmic marginal utilities (\cref{app:blotto:log})\\\addlinespace[3pt]
\texttt{slicing.py} & Derivatives and the sign of the cubic coefficient for CES preferences with parameters above two (\cref{app:ces:upper})\\\addlinespace[3pt]
\texttt{routing.py} & Two determinants for routing on parallel links (\cref{app:thm:cycle:route:proof})\\\addlinespace[3pt]
\texttt{cubic\_network.py} & Numerical values and inequalities for the periodic orbit with cubic delays and its stability (\cref{app:cubic:path,app:cubic:stability})\\
\bottomrule
\end{tabularx}
\end{center}

\end{document}